\newcommand{\beq}{\begin{equation}}
\newcommand{\eeq}{\end{equation}}
\newcommand{\bea}{\begin{eqnarray}}
\newcommand{\eea}{\end{eqnarray}}
\newcommand{\gsim}{\lower.7ex\hbox{$\;\stackrel{\textstyle>}{\sim}\;$}}
\newcommand{\lsim}{\lower.7ex\hbox{$\;\stackrel{\textstyle<}{\sim}\;$}}

\def\tb{\tan\beta}
\newcommand{\mH}{M_H}

\documentclass[12pt]{article}
\pdfoutput=1
\usepackage{geometry,amsmath,amsfonts}
\usepackage{slashed}
\usepackage{graphicx,epsfig}
\usepackage{epstopdf}
\usepackage{amssymb}
\usepackage{verbatim}
\usepackage{xcolor}
\usepackage{multirow}
\usepackage{subfig}
\usepackage{cite}
\usepackage{float}
\usepackage{url}
\usepackage{setspace}

\numberwithin{equation}{section}
\usepackage{chngcntr}\counterwithin{figure}{section}\counterwithin{table}{section}

\begin{document}
\thispagestyle{empty}

\vspace*{5mm}

\hfill December 2026

\vspace*{.7cm}

\begin{center}

{\sc\Large\bf The Anatomy of Electroweak Symmetry Breaking:}

\vspace{0.3cm}

{\large\Large\bf The Higgs sector after the LHC}

\vspace{1cm}

{\sc\large Abdelhak DJOUADI} 
\vspace*{7mm} 

Departamento de F\'{\i}sica Te\'orica y del Cosmos and CAFPE,\\
Universidad de Granada, E--18071 Granada, Spain.\vspace*{5mm}

\end{center}

\begin{abstract}
Almost fifteen years after the discovery of the Higgs boson, and at the end of the third run of the LHC before its high--luminosity phase, we review what has been learned about the Higgs sector and what remains to be explored. The mass of 125~GeV lies in the range predicted by the electroweak precision data, and all the properties of the new particle measured so far agree with the predictions of the Standard Model (SM). 
We first discuss the SM Higgs boson: the theoretical predictions for its decay and production rates and their uncertainties, the search channels that led to the discovery and its implications for the electroweak precision data, the stability of the vacuum and a fourth fermion generation, and the precision measurements at the LHC of its couplings, total width, spin and CP properties, and of Higgs pair production and the self--coupling. 
We then confront supersymmetric extensions with the LHC data: the minimal supersymmetric model, with the implications of the 125~GeV mass for the scale of supersymmetry, the phenomenology of the heavier Higgs bosons and the constraints from their searches, as well as its CP--violating and next--to--minimal versions. 
Non--supersymmetric extensions are reviewed next: singlet scalars and pseudoscalars, including axion--like particles, two--Higgs doublet models with or without additional singlets and their connection to dark matter, and models with three doublets or with triplets. 
Finally, we summarize the prospects at the high-luminosity LHC and at future colliders, in particular ${\rm e^+e^-}$ Higgs factories, a hadron machine with an energy up to 100 TeV and a muon collider, and discuss the role of the Higgs sector in cosmology.

\noindent This review, which closes with a short epilogue, follows the two Tomes of ``The Anatomy of Electroweak Symmetry Breaking'' which, twenty years ago, reviewed the Higgs sector of the SM and of its minimal supersymmetric extension on the eve of the LHC.\vspace*{1.5cm}

\noindent {\it  This review is dedicated to the memory of Peter Zerwas.
 He was a kind and honorable man, a mentor and a dear collaborator, who
made major contributions to Higgs pheno\-menology; many of the topics discussed in this review owe a great deal to him.}

\end{abstract}


\newpage

\setlength{\parskip}{0.8mm}
\setlength{\parskip}{0.8mm}
\tableofcontents
\setlength{\parskip}{0.14cm}
\newpage
\setcounter{section}{0} 
\renewcommand{\thesection}{}

\section{Preamble}

\subsubsection*{The Higgs discovery: a moment of triumph}\vspace*{-2mm}

On 4 July 2012, in a historic seminar held at CERN, the ATLAS and CMS collaborations announced the observation of a new particle with a mass of about 125 GeV and with the properties expected for the Higgs boson~\cite{ATLASdisc,CMSdisc}. Each experiment detected the signal with a significance of at least five standard deviations, mainly in the $\gamma\gamma$ and $ZZ^*\to 4\ell$ channels. The discovery ended a search that had lasted several decades. The LEP experiments had excluded the low mass range~\cite{LEPHiggs}, while the electroweak precision measurements indicated that the particle should be relatively light~\cite{LEPEWWG,LEPEWWG_2}. At the LHC, the data collected in 2010 and 2011 excluded some of the expected mass range and revealed an excess of events around 125 GeV at the end of 2011; the data of the first half of 2012 turned this excess into a discovery.

The discovery was first of all a triumph for the accelerator physicists and engineers who designed and built the Large Hadron Collider~\cite{LHCmachine}. Approved in 1994 and installed in the 27 km tunnel of LEP, the LHC uses more than a thousand superconducting magnets operating in superfluid helium to collide protons at unprecedented energies and luminosities. Its start was difficult: a few days after the first beams circulated in September 2008, an electrical fault between two magnets caused serious damage~\cite{LHCincident}, and it took more than a year of repairs before the machine could be restarted, at about half of its design energy. The rapid increase of the luminosity that followed made the discovery possible earlier than anticipated.

It was also a triumph for the experimental collaborations. ATLAS and CMS are general--purpose detectors of unprecedented size and complexity, designed, built and operated over two decades by collaborations of several thousand physicists, engineers and technicians~\cite{ATLASdet,CMSdet}, and their enormous amount of data is processed on the worldwide LHC Computing Grid. The discovery relied on the selection of extremely rare events in an overwhelming background, and its credibility owed much to the fact that two independent experiments, with different technologies and methods, reached the same conclusion at the same time.

And it was a triumph for the theoretical particle physics community. The particle had been predicted almost fifty years earlier, as will be discussed shortly. Its properties had been calculated in detail long before it was observed, and the search strategies had been prepared over decades in numerous phenomenological studies, starting from the mid-1970s~\cite{Ellis:1975ap}. They were then summarized in reviews such as ``The Higgs Hunter's Guide''~\cite{Gunion:1989we} in the early 1990s and the two Tomes of ``The Anatomy of Electroweak Symmetry Breaking''~\cite{Tome1,Tome2} twenty years ago. In the years preceding the discovery, theorists and experimentalists joined forces in the ``LHC Higgs Cross Section Working Group'' to provide the most precise predictions for Higgs production and decay~\cite{YR1,YR2,YR3,YR4}, a collaboration that continues today~\cite{HXSWGweb}.

Beyond particle physics, the discovery was a success for science in general. A particle whose existence had been inferred from the requirement of consistency of a theory was found, decades later, in the mass range indicated by the theory and by the indirect measurements, a striking illustration of the predictive power of physics. The discovery was hailed as the breakthrough of the year~\cite{ScienceBreakthrough}, and just a year later Englert and Higgs (Brout had unfortunately passed away a year before the discovery) received the Nobel Prize in Physics~\cite{Nobel,Nobel_2}. It was also a success for international cooperation, as the LHC and its experiments were built and are operated by scientists from all over the world gathered around CERN.

\subsubsection*{The Standard Model: Standarissimo \ldots }\vspace*{-2mm}

The discovery of the Higgs boson completed the Standard Model (SM) of particle physics, the theory that describes in a unified framework three of the four interactions in nature: the electromagnetic, weak and strong forces. The history of the construction of the model, and in particular of the mechanism of electroweak symmetry breaking, of which the Higgs boson is the physical remnant, was long and eventful; see Refs.~\cite{Ellis:1975ap,HiggsWeinberg,Quigg2015,Ellis:2012sy} for reviews. We simply recall that the mechanism proposed in 1964 by Brout and Englert~\cite{EB}, Higgs~\cite{Higgs,Higgs_2} and Guralnik, Hagen and Kibble~\cite{GHK}, and incorporated in the electroweak theory by Weinberg and Salam~\cite{GWS,GWS_2,GWS_3}, generates, in a mathematically consistent manner, the masses of the gauge bosons and of the fermions through a scalar field, and predicts the existence of a new particle, the Higgs boson. After the discovery of the neutral currents in the 1970s, of the $W$ and $Z$ bosons in the 1980s and of the top quark in the 1990s, and the precision tests performed at the LEP and SLC experiments~\cite{LEPEWWG,LEPEWWG_2}, the Higgs boson was the last missing piece and the latest success of the model. It is also the second time, after the top quark, that quantum corrections indicated the mass range of a particle before its discovery.

The Higgs boson is unlike any particle known before~\cite{SalamWangZanderighi,Quigg2015}. It is the first observed elementary particle without spin. Its interactions with the other particles, which are of a new kind, distinct from the known gauge interactions, generate  their masses. The Higgs boson interacts most strongly with the heaviest particles, the top quark and the $W$ and $Z$ bosons.  Remarkably, since the discovery, the LHC has confirmed this picture in all the aspects that could be tested~\cite{ATLASNature,CMSNature,ATLASPhysRep,CeruttiSalerno,PDG2026}. The new particle has no spin and has the parity expected for the Higgs boson. It decays into pairs of photons, of $Z$ and $W$ bosons, of $\tau$ leptons and of $b$ quarks, it is produced in association with top quarks, and there is evidence for its decays into muons and into a $Z$ boson and a photon. Its couplings to the gauge bosons and to the fermions of the third generation, and more recently to the second generation, have been measured and found to follow the predicted pattern: when plotted against the masses of the particles, they lie on a straight line over three orders of magnitude, from the muon to the top quark. Its mass is now known with a precision of about one per mille. All its properties are as predicted by the SM, at the level of precision reached so far.

The discovery also settled several questions that had been debated for decades. The particle is light, and the electroweak sector remains weakly coupled at high energies, so that there is no strongly interacting Higgs sector at the TeV scale. Its mass lies precisely in the range indicated by the precision measurements, a remarkable confirmation of the theory at the quantum level. A fourth generation of fermions is definitely excluded, signaling that the particle spectrum of the model could be complete. Finally, the SM can be extrapolated up to the Planck scale without inconsistency. Intriguingly, the measured Higgs and top quark masses place our universe very close to the boundary between a stable and a metastable vacuum, a situation whose meaning is still unclear.

In short, the SM has emerged from the LHC as a ``Standarissimo'' model~\cite{Tome1,Djouadi2014,Renard}: a complete, consistent and predictive theory that describes all the phenomena observed at colliders. It is now among the best tested theories in physics: its QED sector predicts the anomalous magnetic moment of the electron in agreement with the measurement at the level of one part in $10^{12}$, the electroweak observables measured at LEP and SLC are reproduced at the per--mille level, including the quantum corrections, and the couplings of the Higgs boson, the latest piece of the model, agree with the predictions at the level of five to ten percent.

\subsubsection*{\ldots\ but frustrating and discomforting}\vspace*{-2mm}

This triumph, however, is not the end of the story, and it is also the source of a deep frustration and, for some, even of despair. The SM is a rather baroque construction. It contains about twenty free parameters, most of them in the couplings of the Higgs boson to the fermions, whose values span many orders of magnitude without any explanation. Why are there three generations of quarks and leptons, and why are their masses so different? Why is the electroweak scale so much smaller than the Planck scale? The three gauge interactions are not truly unified, and gravity is left aside altogether. The Higgs sector, the least constrained part of the model, is also the one that looks the most \emph{ad hoc}: its potential is introduced by hand, and its shape is fixed only by the requirement that the symmetry is broken.
Besides these aesthetic shortcomings, the SM fails to account for several established facts. The neutrinos, considered to be massless in the model, have been shown to be massive, which requires an extension of the model. The visible matter makes up only a small fraction of the energy budget of  the universe, the rest of the matter being  invisible or dark,  for which the SM has no candidate~\cite{Planck}. And the SM cannot explain why the universe contains matter but almost no antimatter: in particular, with the measured Higgs mass, the electroweak phase transition in the early universe was too smooth to generate this asymmetry.

The most pressing theoretical question was the hierarchy problem~\cite{hierarchy,hierarchy_2,hierarchy_3,Veltman}. The Higgs boson, being a spin--zero particle, is extremely sensitive to the physics at higher scales: quantum corrections tend to drive its mass towards the largest scale in the theory, unless the parameters are adjusted with an extraordinary precision. This ``naturalness'' argument suggested that new physics should appear at the TeV scale, precisely the energy range explored by the LHC. Several ideas were developed to address it. In supersymmetry~\cite{SUSY,SUSY_2}, each particle has a partner with a different spin, and the dangerous corrections cancel; in composite Higgs models~\cite{composite,hierarchy_2,composite_3,composite_4}, the Higgs boson is not elementary but a bound state of a new strong interaction; in theories with extra space dimensions~\cite{Antoniadis:1990ew,extradim,extradim_2}, the scale of gravity itself is brought down to the TeV scale. All these scenarios predicted new particles within the reach of the LHC, and many of them also offered a candidate for the dark matter, a weakly interacting massive particle whose abundance would naturally come out right. Supersymmetry, in particular, predicted a light Higgs boson and a rich spectrum of new states. The hopes were high that the LHC would open a new era. Before the LHC started, some physicists had nevertheless discussed a ``nightmare scenario'', in which the LHC would discover a Higgs boson with the properties predicted by the SM and nothing else. It was considered unlikely by most, since it would require a fine--tuning that seemed unacceptable.

The LHC has searched for all these new particles, in all the channels that could be imagined, and has found none. The limits on their masses have been pushed well above the TeV scale, so that the nightmare scenario is, so far, the one realized by nature; the parameters of the simplest supersymmetric models have to be adjusted to accommodate the measured Higgs mass, and the dark matter particle has not been seen either in direct detection by astroparticle physics experiments or at colliders~\cite{DMreview}. During these years, several anomalies raised great hopes before fading away with more data or better calculations: an excess of diphoton events at the LHC (a tragedy for some of us), deviations in the decays of $B$ mesons, a measurement of the $W$ boson mass at the Tevatron, the long--standing discrepancy in the magnetic moment of the muon. Each time, the SM resisted and finally survived.

The resulting frustration has been profound. Naturalness, which guided model building for four decades, has lost much of its credibility, and some theorists have turned to scenarios in which the hierarchy is simply fine--tuned, possibly for anthropic reasons~\cite{splitSUSY,splitSUSY_2}. The scale of new physics, if it exists, may be far above the reach of present machines. In this situation, the community has turned towards precision: new physics too heavy to be produced directly may still leave small imprints in the properties of the known particles, and in particular of the Higgs boson. These effects are described in a model--independent way by effective field theories~\cite{Weinberg:1978kz,BuchmullerWyler,Warsaw,BrivioTrott,deBlas:2017xtg}, which have become the common language for interpreting the data. The Higgs boson, the least known of the SM particles, is the natural place to look.

\subsubsection*{The road ahead. Quo vadis?}\vspace*{-2mm}

There are good reasons to believe that the Higgs sector still holds surprises. The couplings to the light fermions of the first and second generations remain to be measured, its total width is only loosely constrained, possible CP--violating interactions have not been excluded, and its decays into invisible or exotic particles could still occur at a small rate. Above all, the shape of the Higgs potential, which determines how the electroweak symmetry was broken in the early universe, remains unknown: the measurements only probe its minimum, and the Higgs self--interactions, which map it out, have not been observed~\cite{SalamWangZanderighi,HHwhitepaper}.

The LHC itself is being upgraded. After the end of its third run in June 2026~\cite{CERNCourierRun3}, it will restart around 2030 as the high--luminosity LHC, which will collect about ten times more data than the previous runs together~\cite{HLLHC}. It will measure most Higgs couplings to a few percent and give a first, though limited, access to the Higgs self--interaction~\cite{CepedaHLLHC}.

For the longer term, the particle physics community has reached a consensus that the next collider should be a Higgs factory, an electron--positron collider in which millions of Higgs bosons would be produced in a very clean environment~\cite{ESPP2020}. After a detailed feasibility study~\cite{FCCFSR} and an extensive consultation~\cite{BriefingBook}, the CERN Council identified in May 2026 the FCC--ee, a circular collider in a new tunnel of about 90 km, as the preferred next flagship project of the laboratory, with a decision expected around 2028~\cite{CERNCouncil2026}; China, which has designed a similar machine, the CEPC~\cite{CEPC}, intends to join the FCC if it is approved, or to propose the CEPC again in 2030. It would measure the Higgs couplings with an accuracy improved by an order of magnitude, determine the total width of the Higgs boson in a model--independent way, and give a first indirect access to its self--coupling. The same tunnel could later host a proton collider at an energy almost an order of magnitude above that of the LHC, the FCC--hh, which would measure the Higgs self--coupling precisely and explore directly a new energy domain. 

Other projects have also been studied: besides CEPC, linear colliders, either in Japan or at CERN~\cite{LCVision}, and, in the longer term, a muon collider~\cite{MuonCollider}. On the theoretical side, this program will require predictions matching the precision of the measurements.

These projects extend over several decades, and many of the physicists who will exploit the full potential of some of these future colliders are not yet born. They require a sustained international effort, major investments and technological developments, from high--field magnets to energy--efficient accelerators. The stakes are high: if the Higgs sector is exactly as predicted by the SM, the precision measurements will push the scale of new physics far above the reach of direct searches and will tell us where to look next; if deviations are found, they will open a window on the physics beyond the SM. 

Either way, the Higgs boson is the most promising guide that we have.

\subsubsection*{The Anatomy of electroweak symmetry breaking, twenty years after}\vspace*{-2mm}

Twenty years ago, at the beginning of 2005, fifteen years after ``The Higgs Hunter's Guide''~\cite{Gunion:1989we}, the two Tomes of ``The Anatomy of Electroweak Symmetry Breaking''~\cite{Tome1,Tome2} attempted to summarize what was known about the Higgs sector on the eve of the LHC. Tome~I was devoted to the Higgs boson of the SM: its theoretical properties, the constraints on its mass, its decays and production at hadron and lepton colliders, and the strategies to detect it and to study its properties. Tome~II did the same for the five Higgs particles of the minimal supersymmetric extension of the SM, the MSSM. At that time, the Higgs boson was hypothetical, its mass was unknown, and the possibility that new physics would appear at the TeV scale was almost consensual.

Looking back at the two reviews with today's knowledge is instructive. Much of their content has been confirmed: the Higgs profile they described, the importance of the gluon--fusion production mechanism and of the higher--order corrections, and the rare decay channels into photons and into four leptons that would allow the discovery were the backbone of the LHC Higgs program. Other parts have become obsolete: a large fraction of Tome~I dealt with a heavy Higgs boson and with strong interactions in the electroweak sector, a possibility now excluded, and much of the parameter space of the MSSM discussed in Tome~II has been ruled out. Also, some developments were not anticipated at all, from the new experimental techniques that turned seemingly hopeless channels into important ones to the extraordinary precision reached by the theoretical predictions and the experimental measurements. The expectations for the timescale were, as usual, too optimistic: the Higgs factory that was expected to follow the LHC within a decade is still to be built.

The twenty years that separate us from the two reviews have brought a wealth of new results that they could not contain: the discovery itself and the study of the Higgs boson in all its accessible channels; a new generation of theoretical predictions, with an accuracy that matches that of the measurements; new tools and methods, both in theory and in experiment; the exclusion of large parts of the parameter space of the extensions of the SM; and detailed studies of the physics potential of the future colliders.

After twenty years, a discovery, three runs of the LHC, an enormous number of studies, considerable theoretical progress and a radical change in the experimental analyses, the time has come for a third part of the ``Anatomy''. Its aim is to describe what has happened since the two reviews, to take stock of what we have learned about the Higgs boson and of what remains to be learned, and to discuss the prospects for the coming decades. It can be seen as a \emph{first epilogue}: an epilogue, because the main question of the earlier studies, the existence of the Higgs boson and its basic properties, has been answered; a first one, because the story is far from over, and the Higgs factory and the higher--energy machines that will follow will undoubtedly require another one.\vspace*{-3mm}

\subsubsection*{Organization of the review}\vspace*{-3mm}

The review is organized in four chapters, followed by a short epilogue.
In chapter~\ref{chap:1}, we discuss the Higgs boson of the SM. We first recall its profile, i.e.\ its couplings, decays and production modes, and the theoretical progress achieved since 2012. We then summarize the way to the discovery, from the LEP and Tevatron searches to the observation by ATLAS and CMS. We next discuss the immediate implications of the discovery: the agreement of the measured mass with the value indicated by the electroweak precision data, the exclusion of a fourth generation of fermions, which indicates that the particle spectrum of the SM is complete, and the extrapolation of the model to very high scales with the question of the stability of the electroweak vacuum. The chapter ends with the LHC precision measurements: the Higgs couplings to gauge bosons and fermions, its total width and the invisible decays, its spin and CP properties and, finally, Higgs pair production and the self--coupling.

In chapter~\ref{chap:SUSY}, we discuss the supersymmetric extensions of the SM. After a summary of the Higgs sector of the MSSM and of the important radiative corrections, we discuss the implications of the measured $h$ mass and couplings, which led to the hMSSM approach in which the Higgs sector is described by only two parameters, $M_A$ and $\tb$. We then present the phenomenology of the heavier $H,A,H^\pm$ states at the LHC, including the interference effects and the impact of the superparticles, and the constraints from the LHC searches, which exclude a large part of the parameter space. The chapter ends with the non--minimal extensions, the CP--violating MSSM and the NMSSM with its additional singlet states.

In chapter~\ref{chap:3}, we discuss the non--supersymmetric extensions of the Higgs sector\footnote{In Tome~I, a third tome devoted to non--minimal and non--SUSY extensions of the SM was promised; for several reasons, it was never written. This chapter is an attempt to fulfill this promise, twenty years after.}: the ones with a real or complex singlet, which lead to heavy singlet--like resonances or light scalars; the two--Higgs doublet model in its four types with natural flavor conservation; the two--Higgs doublet model plus a singlet, in particular the 2HD+a model with a light pseudoscalar, which provides a simple framework for dark matter; the connection between the Higgs sector and dark matter in Higgs--portal models; and further extensions such as the CP--violating 2HDM, models with three doublets and models with Higgs triplets.

In chapter~\ref{chap:4}, we discuss the prospects for Higgs physics at the forthcoming machines. We first review the high--luminosity LHC, with the expected determination of the Higgs properties and the reach for new Higgs bosons. We then discuss the FCC--ee and the other lepton colliders with emphasis on the model--independent determination of the Higgs properties and on the access to the top quark and self-couplings. We then turn to the hadron colliders beyond the LHC, in particular the FCC--hh, which will determine the self--coupling precisely and extend the reach for heavy Higgs and new particles to the multi--TeV range. The chapter ends with the role of the Higgs boson in cosmology and astroparticle physics.

An epilogue on what we have learned about the Higgs sector closes the review.

A few words of explanation and warning are in order. As in the two previous reviews, the point of view is mainly that of a theorist, with its own prejudices, but the experimental results are the backbone of the discussion. The review does not attempt to be exhaustive, nor to rederive the material already presented in the two Tomes\footnote{When a topic discussed there has not evolved, we simply refer to the relevant section, as §I.x or §II.x.} and for further details we refer to the many excellent reviews that have appeared since the discovery~\cite{DittmaierSchumacher,Ellis2013,Djouadi2014,Quigg2015,Spira2017,DawsonEnglertPlehn,DjouadiGrazzini,SalamWangZanderighi,ATLASNature,CMSNature,ATLASPhysRep,CeruttiSalerno,PDG2026,Dawson:2022zbb}. Conversely, some of the material discussed here, e.g.\ on the extended Higgs sectors and on the physics at future colliders, has been developed in our own work over the last two decades, and the choice of topics and the emphasis certainly reflect the interests of the author. The experimental results are those available at the end of 2026; many analyses with the full Run~II and Run~III data are still ongoing and some results will soon be superseded. Numerous figures are taken from the experimental and phenomenological publications, with due reference; some were produced for this review. Finally, the reference list is necessarily incomplete and reflects the author's own reading: INSPIRE lists more than 20,000 papers with ``Higgs'' in the title; I apologize in advance for those I missed.

\setcounter{section}{0} 

\newpage

\newpage

\setcounter{section}{0}
\renewcommand{\thesection}{\arabic{section}}

\setcounter{section}{0} 
\newcommand{\tcr}{\textcolor{red}}

\section{The Higgs boson of the SM}
\label{chap:1}

In this chapter, we discuss the basic elements that allowed for the observation of the SM Higgs boson at the LHC, the first implications of its discovery and the precision measurements of its properties that followed~\cite{Tome1,Gunion:1989we,Spira2017,DawsonEnglertPlehn}. We first summarize the properties of the Higgs boson and, in particular, its couplings to fermions, gauge bosons and its self-couplings. We then present the impressive theoretical knowledge on its decay modes and production mechanisms at hadron colliders, as they were available in 2012 and also their present status.  Finally, we describe the various search channels and their backgrounds as well as the discovery itself. In the  following section, we discuss the immediate implications of the discovery and the reasons for considering it as a triumph of the SM: the measured Higgs mass is exactly the one indicated by the electroweak precision data, this mass value allows for the model to be extrapolated up to the Planck scale while keeping the electroweak vacuum stable and the particle spectrum of the SM is complete and, for instance, there is no room left for a fourth generation of fermions. In a subsequent section, we summarize the precision measurements that allowed to determine the Higgs profile: its couplings, its total and invisible decay widths, its spin-parity quantum numbers and a first glimpse at its scalar potential.  The full results of Run~II and some preliminary results of Run~III will be used. 

\subsection{The profile of the SM Higgs boson} 
\label{sec:1.1}

\subsubsection{The SM Higgs sector in a nutshell}

The profile of the SM Higgs boson, including a description of the electroweak symmetry breaking (EWSB) mechanism, has been described in detail in Tome~I~\cite{Tome1}\footnote{In some instances, we will quote a discussion or an equation given in one of the two Tomes of the review, referring to the corresponding section as \S I.x or \S II.x, where x is the section number.}. Nevertheless, in order to fix the notation and introduce the basic elements that will be used throughout this review, we succinctly describe the SM Higgs sector and list the input parameters that are needed to describe the properties of its unique Higgs boson. 

In the SM, the basic Lagrangian which describes the strong and electroweak interactions is invariant under the ${\rm SU(3)_c \times SU(2)_L \times U(1)_Y}$ local symmetry when the gauge and fermion fields are kept massless~\cite{EB,Higgs,Higgs_2}. To generate the particle masses in a gauge invariant and renormalizable way,  one introduces a doublet of complex scalar fields with hypercharge $Y_\Phi=+1$
\begin{eqnarray}
\Phi= \left( \begin{array}{c} {\Phi^+} \\ {\Phi^0} \end{array} \right) \, , 
\end{eqnarray}
to which the following ${\rm SU(2)_L \times U(1)_Y}$ invariant scalar potential  
is associated
\begin{eqnarray} 
V(\Phi)=\mu^2 \Phi^\dagger \Phi+  \lambda ( \Phi^\dagger \Phi)^2\, ,     \label{Vscalar}
\end{eqnarray} 
where the quartic coupling $\lambda$ is positive and the mass squared term $\mu^2$ is negative. The neutral component of the field then develops a non--zero vacuum expectation value (vev)
\begin{eqnarray} 
\Phi \to \frac{1}{\sqrt 2} \bigg( \begin{array}{c} {0} \\ {v + H} \end{array} \bigg)\, , \ \ 
v=\sqrt{- \mu^2/\lambda} =1/(\sqrt{2} G_F)^{1/2}\simeq246~{\rm GeV} \, ,
\end{eqnarray} 
with $G_F$ the Fermi constant. Three degrees of freedom, the would--be Goldstone bosons, form the longitudinal components of the $W$ and $Z$ gauge bosons which get their masses
\begin{eqnarray}
M_W = \frac12  vg_2, ~~M_Z= \frac12 v  \sqrt{g^2_2+g_1^2} \, ,
\end{eqnarray}
where $g_2$ and $g_1$ are the ${\rm SU(2)_L}$ and ${\rm U(1)_Y}$ coupling constants. The mechanism leaves the photon massless and the residual ${\rm U(1)_{\rm QED}}$ gauge symmetry unharmed. The remaining degree of freedom will correspond to the scalar Higgs boson $H$.

We note that the weak boson masses are related to the electroweak mixing angle $\theta_W$ by 
\begin{eqnarray}
\sin^2\theta_W = \frac{g_1^2}{g_2^2 + g_1^2} = \frac{e^2}{g_2^2} =1 - \frac{M_W^2}{M_Z^2} \quad \Rightarrow \ \rho= \frac{M_W^2}{M_Z^2 \cos^2\theta_W} =1 \, .  
 \end{eqnarray}
 The fact that the $\rho$ parameter, which measures the relative strength of the neutral and charged currents, is equal to unity at leading order is a direct consequence of the choice of the representation of the Higgs field that allows EWSB. Indeed, in a model which makes use of an arbitrary number of Higgs multiplets $\Phi_i$ with isospin $I_i$,  third component $I_i^3$ and vacuum expectation values $v_i$, one obtains for
this parameter
\beq
\rho= \frac{\sum_i \left[ I_i (I_i+1) -(I_i^3)^2\right] v_i^2}
{2 \sum_i (I_i^3)^2 v_i^2} \, , 
\label{eq:rho}
\eeq
which is automatically equal to one for an arbitrary number of doublet and singlet fields, as a result of a custodial SU(2) global symmetry, which is broken at the loop level. This is the primary reason why extensions of the Higgs sector with only doublet and singlet fields are in general favored: higher Higgs representations, like triplets, need some fine--tuning among the various vevs in order to  keep the  value of $\rho$ close to one. 

As noted by Weinberg \cite{GWS,GWS_2,GWS_3}, the fermion masses can also be generated by the same field $\Phi$ and its conjugate  $\tilde{\Phi}= i\tau_2 \Phi^*$ which  has hypercharge $Y_\Phi$=--1, when introducing a Yukawa-type Lagrangian relating the left-- and right--handed fermion fields.  In the case of the  first generation, where the left-- and right--handed fermion fields correspond to the SU(2) multiplets 
\begin{eqnarray}
L= \bigg( \begin{array}{c} \nu_e \\ e^- \end{array} \bigg)_L \, , \  
e^-_R  \, , \ \ Q= \bigg( \begin{array}{c} u \\ d \end{array} \bigg)_L,\ \ 
u_R \, ,\ d_R \, ,
\end{eqnarray} 
the Yukawa Lagrangian is simply given by
\begin{eqnarray}
{\cal L}_{\rm Yukawa}= -\lambda_{e} \, \bar{L} \, \Phi \, e_{R}  
- \lambda_{d} \, \bar{Q} \, \Phi \, d_{R}
- \lambda_u \, \bar{Q} \, \tilde{\Phi} \, u_R    \ + \ {\rm  h.c.} \, .
\end{eqnarray}
It can be generalized to three unmixed generations, giving a Higgs interaction Lagrangian 
\begin{eqnarray} 
{\cal L}_H  &\! =\! &   g_{HWW}  H  W_{\mu}^+ W^{- \mu} +  g_{HZZ}  
H Z_{\mu} Z^{\mu}- \sum_f   g_{Hff}  H  \bar f_L  f_R  \! + \! {\rm h.c.} \, .
\end{eqnarray}
The Higgs interactions with particles increase with their masses
and the couplings to gauge bosons and fermions  can be written as
\begin{eqnarray}
\label{higgs_coupling}
g_{Hff} = m_f/v \, ,  \ g_{HWW}= 2 M^2_W/v \, , \  g_{HZZ}=M^2_Z/v\, .
\end{eqnarray}

To be complete, there are also Higgs  self--interactions, residual of those of
the original field $\Phi$ appearing in the potential of eq.~(\ref{Vscalar}), and the magnitude of the Higgs  triple and quartic self--interactions are proportional to $M_H^2$ and are given by
\begin{eqnarray}
\lambda_{HHH}= 3 M_H^2/v~, ~~~ \lambda_{HHHH}= 3 M_H^2/v^2.
\label{eq:HHHcouplings}
\end{eqnarray}
The self-couplings can also be given in terms of the quartic coupling of the scalar potential $\lambda$ which is related  to the Higgs mass by 
\beq 
\lambda= M_H^2/(2v^2) \, .
\eeq

In this review, we will also often need the couplings of the gauge bosons to fermions and we  introduce them here.  For a given fermion $f$, in terms of its electric charge
$e_f$ in units of the proton charge $e$, its left--handed and right--handed weak
isospin  $I_f^{3L,3R}$ (in the case of SM fermions one has $I_f^{3L} = \pm
\frac{1}{2}$ while $I_f^{3R} = 0$ but we keep the latter non--zero to generalize
to other fermion isospin assignments), and the weak mixing parameter $\sin^2 \theta_W$ that we will often denote $s_W^2\!=\!1\!-\!c_W^2 \!\equiv \!\sin^2 \theta_W$, one can write the vector and axial--vector fermion couplings  to the $Z$ boson as
\beq
v_f = \frac{ \hat{v}_f} { 4 s_W c_W} = \frac{ 2I_f^{3L}+ 2I_f^{3R}-4 e_f s_W^2}{ 4 s_W c_W} \ \ , \ \ a_f = \frac{ \hat{a}_f} { 4 s_W c_W} = \frac{ 2I_f^{3L}+
2I_f^{3R}}{ 4 s_W c_W} \, ,
\label{Zffcouplings}
\eeq
where we also defined the reduced $Z f\bar f$ couplings $\hat{v}_f, \hat{a}_f$
which, for instance in the case of the electron read  $\hat{v}_e= -1+4
s_W^2$ and $\hat{a}_e= -1$. As for the $W$ boson, its vector and axial--vector
couplings to fermions of a same doublet are simply given by (ignoring  fermion mixing in the case of quarks and generalizing to arbitrary isospin) 
\beq
v_f = a_f = \frac{2I_f^{3L}+ 2I_f^{3R}}{2 \sqrt{2}s_W} = \frac{\hat a_f}{2\sqrt2\, s_W} \, .
\label{Wffcouplings}
\eeq

In the numerical analyses performed in this review, and unless stated otherwise, we use the SM input parameters given in Table~\ref{tab:SMinputs}, taken from the 2026 edition of the Review of Particle Physics~\cite{PDG2026}. For the weak mixing angle, we give both the on--shell value defined from the $W$ and $Z$ boson masses, $\sin^2\theta_W\equiv1-M_W^2/M_Z^2$, and the value $\hat s^2_Z\equiv\sin^2\hat\theta_W(M_Z)$ in the $\overline{\rm MS}$ scheme; similarly, the electromagnetic coupling is given in the $\overline{\rm MS}$ scheme at the scale $M_Z$. The quark masses are given in the $\overline{\rm MS}$ scheme, except for the top quark mass which is the average of the direct measurements. The masses of the electron, $m_e=0.511$ MeV, and of the $u$ and $d$ quarks, $\bar m_u\simeq2.2$ MeV and $\bar m_d\simeq4.7$ MeV at the scale of 2 GeV, are negligible in most of the discussions, and the neutrinos are considered as massless. In the quark sector, we will most of the time ignore the Cabibbo--Kobayashi--Maskawa (CKM) mixing and the associated CP--violating phase.

\begin{table}[!h]
\begin{center}
\renewcommand{\arraystretch}{1.2}
\begin{tabular}{|l|l||l|l|}\hline
$\hat\alpha^{-1}(M_Z^2)$ & $127.930\pm0.008$ & $m_\tau$ & $1.7769\pm0.0001\,$GeV \\
$G_F$ & $1.1663788(6)\! \times \! 10^{-5}\,$GeV$^{-2}$ & $m_\mu$ & $105.658$ MeV \\
$\alpha_s(M_Z^2)$ & $0.1180\pm0.0009$ & $m_t$ & $172.52\pm0.33$ GeV \\
$M_W$ & $80.3625\pm0.0077$ GeV & $\bar m_b(\bar m_b)$ & $4.183\pm0.007$ GeV \\
$M_Z$ & $91.1879\pm0.0020$ GeV & $\bar m_c(\bar m_c)$ & $1.2729\pm0.0045$ GeV \\
$\sin^2\theta_W$ ; $\hat s^2_Z$ & $0.22334(15)$ ; $0.23122(4)$ & $\bar m_s(2\,{\rm GeV})$ & $92.9\pm0.7$ MeV \\ \hline
\end{tabular}
\caption{The SM input parameters used in this review~\cite{PDG2026}: the $\overline{\rm MS}$ electromagnetic coupling, the Fermi constant, the strong coupling, the $W$ and $Z$ boson masses and the weak mixing angle in the on--shell and $\overline{\rm MS}$ schemes (left), and the masses of the charged leptons and quarks of the second and third generations (right). The top quark mass is the LHC combination of the direct measurements~\cite{topLHCcomb}.} 
\label{tab:SMinputs}
\end{center}
\vspace*{-9mm}
\end{table}

To these inputs, one has to add the Higgs boson mass, the last free parameter of the SM, which is now measured to be $\mH=125.13\pm0.11$ GeV~\cite{PDG2026}.  Once this mass is fixed, the profile of the SM Higgs boson is completely determined: since its couplings to fermions and gauge bosons, as well as the self-couplings, are proportional to their masses, all its production cross sections and decay widths are predicted. We will discuss these two aspects in the following sections, first assuming that $M_H$is not known (as it was the case before discovery) and lies in the range 100 GeV to 1 TeV. This will be very useful later,  when we will discuss the various extensions of the SM.

\subsubsection{Higgs decays}

Since the Higgs couplings to fermions and gauge bosons are proportional to their masses, the Higgs boson tends to decay into the heaviest particles allowed by phase space~\cite{Tome1,Spira:1997dg,Djouadi:1997yw}. Above the $WW,ZZ$ kinematical thresholds, $M_H \gsim 180$ GeV, a heavy SM-like Higgs boson was then  supposed to decay into $H\to WW$ and $ZZ$ pairs and above the $t\bar t$ threshold,  $M_H \gsim 350$ GeV, also into $tt$ pairs. As the partial widths are proportional to $M_H^3$ in the weak boson and only to $M_H$ in the fermionic cases, the decays $H \to WW$ and $H\to ZZ$ where largely dominant at high Higgs masses, with branching fractions close to $\frac23$ and $\frac13$, respectively.  Below the $WW,ZZ$ threshold, $M_H \lsim 160$ GeV, the Higgs should mainly decay into $H \to b\bar b$ pairs,  to a lesser extent to $H \to \tau^+\tau^-$ and $H\to c\bar c$ pairs and much more rarely into $H\to \mu^+\mu^-$ and $H\to s\bar s$  final states; the decays into the lighter first generation fermions are negligible. However three interesting features occur. 

-- In the range  $2M_W \lsim M_H \lsim 2M_Z$, the Higgs will decay almost 100\%  of the time into $WW$ final states as the two-body $ZZ$ channel is kinematically closed. This is the reason which allowed the Tevatron experiments, slightly before the LHC started operation, to exclude part of the  $M_H \approx 160$--180 GeV region in their search for the SM Higgs boson~\cite{Tevatron-H}.  
 
 -- Below the $WW$ threshold, $M_H \lsim 2M_W$, the two decays $H\to WW^*,ZZ^*$ are both kinematically closed, but one of the gauge bosons could be off-shell and decays into an almost massless fermion pair~\cite{Rizzo:1980gz,Keung:1984hn}. The strength of the couplings $g_{HVV} \propto M_V$,  compared to $g_{Hbb} \propto m_b$, compensates for the virtuality of the $W^*$ or $Z^*$ state and the additional electroweak coupling. In fact, the decays into $W W^*$, and to a lesser extent $ZZ^*$, become important already above $M_H \approx 120$ GeV and dominate above $M_H \approx 140$ GeV. 
 
 -- For Higgs masses below $M_H \approx 140$ GeV, the loop induced decays into the massless gluons and photons, as well as decays into a photon and a $Z$ boson,  become relevant although they occur at a higher order in perturbation theory~\cite{Ellis:1975ap,Shifman:1979eb,Cahn:1978nz,Bergstrom:1985hp}.  In the case of $H\to gg$, the decay is mediated mainly by the top quark,  with a small contribution from its interference with the bottom quark. In the case of $H \to \gamma \gamma$ and $Z\gamma$,  $W$ loops come in addition to the top quark ones. These decays again take advantage of the size of the Higgs to the heavy loop particles compared to the smaller $g_{Hbb}$ coupling. While the $H\to gg$ decay will compete with the subleading Higgs decays into $cc$ and $\tau^+\tau^-$, thanks to the not too small value of $\alpha_s$, the $H \to \gamma\gamma$ and $Z\gamma$ decays are very rare, as a result of the much smaller electroweak coupling. However, they provide a very clear signature as we will see later.  

\begin{figure}[!h]
\begin{center}
\includegraphics[width=\textwidth]{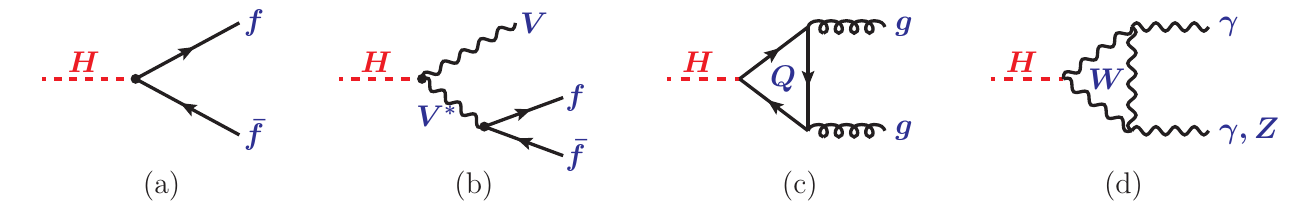}
\caption{Feynman diagrams for the main decay modes of the SM Higgs boson: (a) the decays into fermion pairs, (b) the decays into a real and a possibly virtual gauge boson, $H\to VV^*\to Vf\bar f$, (c) the loop--induced decay into gluons, mediated by heavy quarks, and (d) the loop--induced decays into two photons or a $Z$ boson and a photon, mediated by $W$ boson loops (and by heavy fermion loops, not shown).}
\label{fig:diagrams}
\end{center}
\vspace*{-2mm}
\end{figure}

These channels, the Feynman diagrams of which are shown in Fig.~\ref{fig:diagrams}, have been discussed at length in \S I.2 and will be only summarized here, highlighting the new developments. Detailed accounts have also been given elsewhere, see e.g. the recent Ref.~\cite{HdecayUpdate}. 

 \underline{Decays into fermion pairs.} 
 
 The Higgs partial decay width into  fermion pairs is given at leading order (LO) by~\cite{Resnick:1973vg,Ellis:1975ap}
\beq
\Gamma(H\to f\bar f)=\frac{N_c^f\,G_F\,m_f^2}{4\sqrt2\,\pi}\,\mH\,\beta_f^3\,,\qquad \beta_f=\left(1-4m_f^2/\mH^2\right)^{1/2},
\label{gamma-ff}
\eeq
with $N_c^f=3\,(1)$ being the color factor for quarks (leptons). For the decays into quarks, large QCD corrections have to be included. The NLO QCD corrections~\cite{BraatenLeveille,Sakai,InamiKubota,DreesHikasa,DreesHikasa_2,Djouadi:1995gt} are large because of the logarithms $\alpha_s\log(\mH^2/m_q^2)$, which can be absorbed by using the running $\overline{\rm MS}$ quark masses evaluated at the scale $\mH$ in the Yukawa couplings, $\bar m_b(\mH)\approx2.8$ GeV and $\bar m_c(\mH)\approx0.62$ GeV. In the limit $\mH\gg m_q$, the QCD corrections then reduce to the multiplicative factor $(1+5.67 \alpha_s/ \pi+(35.94-1.36N_F){\alpha_s^2}/{\pi^2}+\cdots)$, with $\alpha_s\equiv\alpha_s(\mH)$ and $N_F$ the number of light flavors. The NNLO corrections~\cite{Gorishnii,Gorishnii_2,Gorishny:1983cu,Kataev:1993be,Surguladze:1994gc,Larin:1995sq,Chetyrkin:1995pd,Melnikov:1995yp,Chetyrkin:1996sr,Kataev:1997cq} amount to a few percent, and the decay width is known to N$^4$LO, i.e.\ order $\alpha_s^4$\cite{Baikov2006,Herzog:2017dtz}, with a remaining scale uncertainty at the per--mille level; fully differential NNLO calculations are also available~\cite{AnastasiouHbb,DelDucaHbb,Bernreuther:2018ynm,Primo:2018zby,Behring:2019oci,Somogyi:2020mmn,Wang:2023xud,Chen:2024hbb,Sang:2024hbb,Wang:2024hbb}.  

The much smaller electroweak corrections to the decays into fermions are known at one loop~\cite{FleischerJegerlehner,KniehlHff,DabelsteinHollik,BardinHff} and amount to a few percent, and the mixed QCD--electroweak corrections have been computed as well~\cite{Spira2017,Kniehl:1994ph,Kwiatkowski:1994cu,Chetyrkin:1996wr,Mihaila:2015lwa,Chaubey:2019lum}. In the most recent update of the branching ratios~\cite{HdecayUpdate}, the decay into strange quarks has been reconsidered: the part of $H\to s\bar s$ that is induced by the strange Yukawa coupling, with a branching ratio of about $2\times10^{-4}$, has been separated from the contributions in which the strange quarks are produced in the splitting of a gluon from $H\to gg$, and the Dalitz decays $H\to s\bar s+g/\gamma$ have been studied, in view of a possible measurement of the strange Yukawa coupling at future $e^+e^-$ colliders.

Note finally that for a heavy Higgs boson (to be considered in extended Higgs sectors), decays into top quark pairs are relevant above the $M_H\! = \! 2m_t$ threshold. In this case, mass effects have to be included when considering the NLO QCD radiative corrections \cite{Djouadi:1994gf}. Again, the small QCD corrections beyond NLO and the electroweak corrections have been reviewed in Refs.~\cite{Djouadi:1995gv,Tome1}. We should note that slightly below the $M_H\! = \! 2m_t$ threshold, the off mass--shell decay possibility  $H \to tt^* \to tbW$ is also present and can have a sizable impact 
in some (beyond the SM) cases  \cite{Djouadi:1995gv}.

\underline{Decays into massive gauge bosons.} 

Above the $2M_V$ thresholds, the partial widths for the decays into $V=W,Z$ pairs read~\cite{Gunion:1989we,Tome1}
\beq
\Gamma(H\to VV)=\frac{G_F\,\mH^3}{16\sqrt2\,\pi}\,\delta_V\,\sqrt{1-4x}\,\left(1-4x+12x^2\right),\qquad x=M_V^2/\mH^2,
\label{HVV-2}
\eeq
with $\delta_W=2$, $\delta_Z=1$; for large Higgs masses, the Higgs boson decays mostly into longitudinal gauge bosons, whose wave functions are linear in the energy, and the widths grow like $\mH^3$. For $\mH\approx125$ GeV, one of the gauge bosons is off its mass shell, and the widths of the decays $H\to VV^*\to Vf\bar f$, summed over the final state fermions $f$, are given by~\cite{Barger:1993wt}
\begin{align}
\Gamma(H\to VV^*)=\frac{3G_F^2M_V^4}{16\pi^3}\,\mH\,\delta'_V & \bigg[\frac{3(1-8x+20x^2)}{(4x-1)^{1/2}}\arccos\left(\frac{3x-1}{2x^{3/2}}\right) \nonumber \\
&-\frac{1-x}{2x}(2-13x+47x^2) -\frac32(1-6x+4x^2)\log x\bigg],
\label{HVVstar}
\end{align}
with $\delta'_W=1$ and $\delta'_Z=\frac7{12}-\frac{10}9\sin^2\theta_W+\frac{40}9\sin^4\theta_W$. Since the virtual gauge bosons then decay into fermion pairs, a complete treatment of the four-body $H\to4f$ processes is in fact necessary. The full NLO QCD and electroweak corrections, including the off--shell effects and the interferences between the $WW^*$ and $ZZ^*$ contributions for identical fermions, have been computed and implemented in the program Prophecy4f~\cite{Prophecy4f,Prophecy4f_2}; they change the partial widths by a few percent. As the Higgs boson turned out to be light (and a heavier one beyond the SM should have reduced couplings to vector bosons), we should no longer worry about the electroweak corrections that grow with the Higgs self--coupling $\lambda= M_H^2/(2v^2)$ and which were discussed in detail in \S I.2. 

Note also that the expressions eqs.~(\ref{HVV-2}) and (\ref{HVVstar}) are typical of a CP--even Higgs boson with SM--like couplings; in this case, the spectrum in the invariant mass $M_*$ of the off--shell $V$ boson peaks close to the kinematical maximum, where the two gauge bosons are at rest, and drops linearly in the velocity $\beta_V$ there
\begin{eqnarray}
\frac{ {\rm d} \Gamma (H \to VV^*) }{ {\rm d}M_*^2} \propto \frac{\beta_V (M_H^4\beta_V^2 + 12M_V^2 M_*^2)}{(M_*^2-M_V^2)^2+ M_V^2 \Gamma_V^2}\, ; \
\beta_V^2 \!=\! \Big[ \!1\!-\!\frac{(M_V\!+\!M_*)^2}{M_H^2} \Big]\Big[ 1\!-\!\frac{(M_V\!-\!M_*)^2}{M_H^2} \Big] \, .~~ \label{dGHVV*}
\end{eqnarray}
The behavior would be completely different for a CP--odd state, whose loop--induced couplings to gauge bosons are antisymmetric: the spectrum would then drop like $\beta_V^3$ at the endpoint (a P--wave instead of an S--wave), a feature that is used to determine the parity of the Higgs boson, as discussed in \S\ref{sec:CP}. 

\underline{Loop induced decays.} 

The decay into gluons proceeds through triangular loops of heavy quarks, essentially the top quark, and its partial width is given at LO by~\cite{Ellis:1975ap}
\begin{eqnarray}
\Gamma(H\to gg)=\frac{G_F\,\alpha_s^2\,\mH^3}{64\sqrt2\,\pi^3}\left|\sum_Q A_{1/2}^H(\tau_Q)\right|^2 ,
\label{eq:Gammagg}
\end{eqnarray}
where the form factor characterizing the loop contribution of a fermion of mass $m_F$, with $\tau_F=\mH^2/4m_F^2$, is given by~\cite{Gunion:1989we}
\begin{eqnarray}
A_{1/2}^{H}(\tau)=\frac{2}{\tau^{2} } \left[\tau+(\tau-1)f(\tau)\right], \ \
f(\tau)=\left\{\begin{array}{ll}\arcsin^2\sqrt{\tau} & \tau\leq1\\
-\frac14\left[\log\frac{1+\sqrt{1-\tau^{-1}}}{1-\sqrt{1-\tau^{-1}}}-i\pi\right]^2 & \tau>1\end{array}\right. .~~
\label{eq:formfactors}
\end{eqnarray}
When the fermion in the loop is very heavy, $\tau_F\to0$, the form factor approaches the constant $A^H_{1/2}=\frac43$, while it vanishes for a light fermion. In the SM, the top quark contribution is thus well approximated by its heavy limit, and the interference with the bottom quark loop amounts to less than 10\%. The QCD corrections to the decay into gluons are very large: about 70\% at NLO in the heavy--top limit~\cite{Djouadi:1991tka,Spira:1995rr,Inami:1982xt}, they are known to NNLO~\cite{ChetyrkinHgg,Chetyrkin:1997un} and N$^3$LO~\cite{BaikovChetyrkinHgg}, with the remaining theoretical uncertainty estimated to a few percent; the finite quark mass effects at NLO are also known \cite{Spira:1995rr} .

Another very important channel is the decay into two photons, which is mediated by all heavy charged particles, the $W$ boson and the heavy fermions. Its partial width reads~\cite{Ellis:1975ap,Shifman:1979eb}
\beq
\Gamma(H\to\gamma\gamma)=\frac{G_F\,\alpha^2\,\mH^3}{128\sqrt2\,\pi^3}\bigg|\sum_f N_c^f e_f^2A_{1/2}^H(\tau_f)+A_1^H(\tau_W)\bigg|^2,
\label{eq:Hgaga}
\eeq
where the $W$ boson form factor is given by
\beq
A_1^H(\tau)=-\left[2\tau^2+3\tau+3(2\tau-1)f(\tau)\right]\tau^{-2},
\label{eq:A1}
\eeq
where $\alpha$ is the fine--structure constant at zero momentum transfer, appropriate for real photons and $e_f$ the fermion charge in units of the proton charge. The $W$ amplitude, which varies from $A_1^H=-7$ for a very light Higgs boson to $-5-3\pi^2/4$ at the $WW$ threshold, dominates: for $\mH=125$ GeV, $A_1^H(\tau_W)\simeq-8.3$, and it interferes destructively with the top quark contribution, $N_ce_t^2A_{1/2}^H(\tau_t)\simeq1.8$. 

The Higgs decay into a $Z$ boson and a photon, which occurs for $M_H > M_Z$,  is also mediated by $W$ and top loops~\cite{Cahn:1978nz}; its partial width reads
\begin{eqnarray}
\Gamma(H\to Z\gamma)=\frac{G_F^2M_W^2\alpha \mH^3}{64\pi^4}\left(1\!-\!\frac{M_Z^2}{\mH^2}\right)^3\bigg|\sum_f N_c^f \frac{e_f\hat v_f}{c_W}A_{1/2}^H(\tau_f,\lambda_f)+A_1^H(\tau_W,\lambda_W)\bigg|^2,~
\label{eq:hzga}
\end{eqnarray}
with $\tau_i=4M_i^2/\mH^2$ and $\lambda_i=4M_i^2/M_Z^2$; the complete form factors can be found in \S I.2.3. For $\mH\!=\!125$ GeV,  they can be approximated by the following series
\bea
A_1^H &\simeq& -4.64 - 0.32\, \frac{M_H^2}{M_W^2} - 0.04\, \frac{M_H^4}{M_W^4} \simeq -5.7\, , \nonumber \\
N_c\, e_t\, \frac{\hat v_t}{c_W}\, A_{1/2}^H &\simeq& \frac{N_c\, e_t\, \hat v_t}{3c_W} \left[ 1 + 0.058\, \frac{M_H^2}{m_t^2} + 0.092\, \frac{M_Z^2}{m_t^2} \right] \simeq 0.32\, ,
\label{eq:HZgapprox}
\eea
to be compared with the exact values $A_1^H=-5.83$ for the $W$ loop and $0.325$ for the top loop (i.e.\ $A_{1/2}^H=0.354$), which is thus an order of magnitude smaller.

These loop--induced decays are particularly important since they are sensitive to heavy particles that couple to the Higgs boson and are too heavy to be produced directly; a striking example is the fourth generation to be discussed later~\cite{Ellis:1975ap,Shifman:1979eb}.  The non-decoupling of these contributions at high loop masses results from the mass dependence of the Higgs couplings which compensates for the damping of the loop amplitude by the same masses. 

Contrary to the decay into gluons, $H\to \gamma\gamma$ and $H\to Z\gamma$  receive small radiative corrections. The NLO QCD corrections to $H\to\gamma\gamma$ were computed first in the heavy--top limit~\cite{ZhengWu,Djouadi:1990aj,DawsonKauffman} and then with the full top mass dependence~\cite{FleischerTarasov,AglietttiHgaga,ActisHgaga,Djouadi:1993ji}; for $\mH\approx125$ GeV, they increase the rate by about 2\%. The two--loop electroweak corrections~\cite{Djouadi:1997rj,FugelKniehl,Aglietti:2004nj,Degrassi:2004mx,DegrassiMaltoniHgaga,PassarinoHgaga,Actis:2008ug} decrease it by a similar amount, and the three--loop QCD corrections are very small~\cite{MaierhoferMarquard}, so that the combined effect of the known corrections is below 1\%. The NLO QCD corrections to $H\to Z\gamma$, computed first numerically~\cite{SpiraDjouadiZerwasZgam,Djouadi:1997hzg} and later analytically~\cite{GehrmannZgam,BoncianiZgam}, are also below 1\%.

\underline{Branching ratios and total width.} 

All the higher order corrections discussed above (and several subleading ones) are implemented in the program HDECAY~\cite{Djouadi:1997yw,Djouadi:2006bz} which had recently a major upgrade twenty years after its first release \cite{Djouadi:2018xqq}. Another program, Prophecy4f~\cite{Prophecy4f,Prophecy4f_2}, 
specializes in the $H\to VV \to 4f$ modes including also the higher orders. 

The resulting branching ratios and the total width of the SM Higgs boson, as obtained by the program HDECAY, are shown in Fig.~\ref{fig:BRwidth}~\cite{Djouadi:1997yw,Djouadi:2018xqq}. For $\mH=125$ GeV, the decay into $b\bar b$ pairs dominates with a branching ratio of about 58\%, followed by the decays into $WW^*$ (21.5\%), $gg$ (8\%), $\tau\tau$ (6\%), $c\bar c$ (3\%) and $ZZ^*$ (2.6\%); the decays into $\gamma\gamma$ and $Z\gamma$ have an order of magnitude smaller branching ratios,  0.23\% and 0.15\% respectively, while the decays into  $\mu\mu$ and $s\bar s$ pairs have very small branching ratios, of order 0.02\%. 

\begin{figure}[!h]
\vspace*{-2.1cm}
\begin{center}
\hspace*{-3.6cm}
\begin{minipage}[c]{0.82\textwidth}\centering\includegraphics[width=\textwidth]{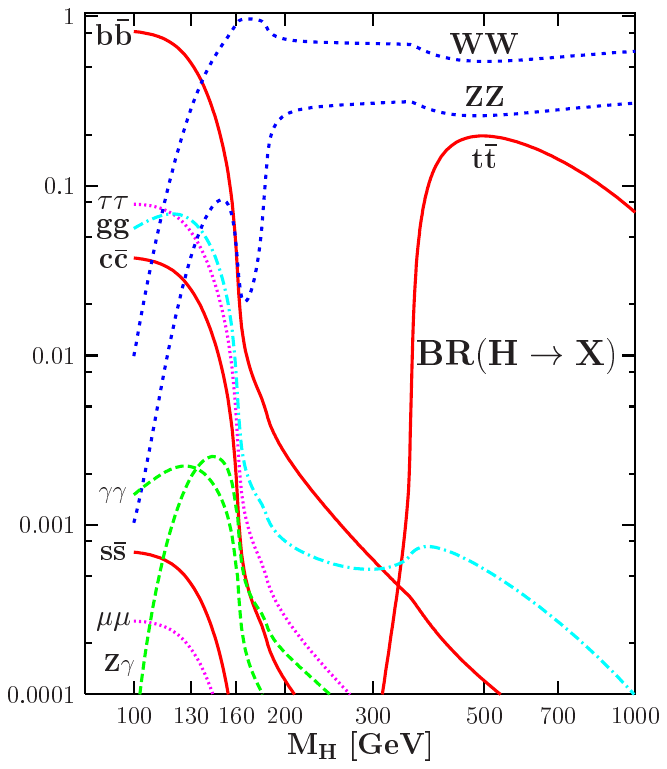}\end{minipage}\hspace*{-4cm}
\begin{minipage}[c]{0.67\textwidth}\centering\includegraphics[width=\textwidth]{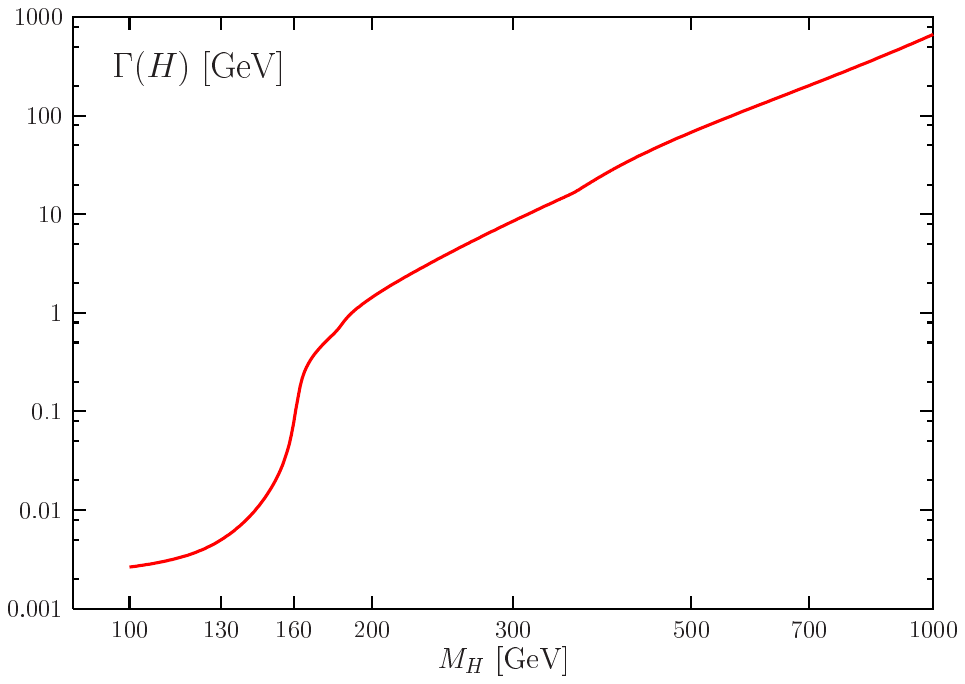}\end{minipage}
\vspace*{-8.5cm}
\caption{The branching ratios (left) and total decay width (right) of the SM Higgs boson as a function of $M_H$ as calculated by HDECAY.}
\label{fig:BR-Hdecay}
\end{center}
\vspace*{-7mm}
\end{figure}

Coming to  the Higgs total decay width, it is shown in the right-hand side of Fig.~\ref{fig:BR-Hdecay}~\cite{Djouadi:1997yw,Djouadi:2018xqq}. For a Higgs boson in the low mass range, $\Gamma_H$ is very small, a few MeV, because the couplings to the dominant $b\bar b$ final state are tiny and the decays into gauge bosons are suppressed by the off--shellness of one of them or both. It grows rapidly above the $WW$ threshold, reaches 1 GeV at the $ZZ$ threshold and becomes comparable to the Higgs mass itself in the TeV range, as shown in the figure above. For $\mH=125$ GeV, the SM predicts a value $\Gamma_H=4.1$ MeV. This width is far too small to be resolved experimentally from the Higgs line shape at the LHC and indirect methods are needed to determine it, as will be discussed later.\vspace*{-2mm} 

\subsubsection{Higgs production}

\begin{figure}[!h]
\begin{center}
\vspace*{-2mm}
\includegraphics[width=\textwidth]{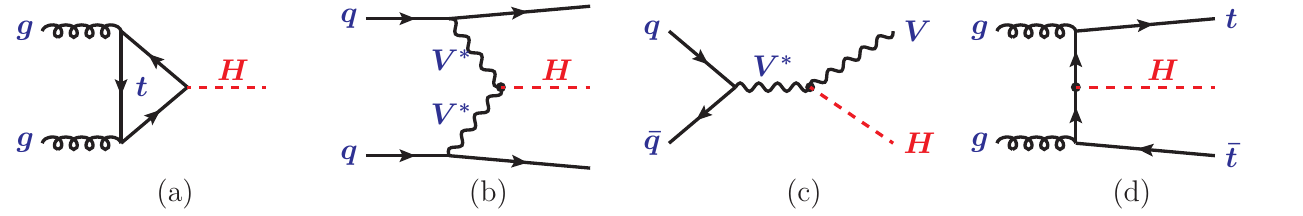}
\caption{Feynman diagrams for the main production channels of the SM Higgs boson at hadron colliders: (a) gluon fusion through a top quark loop, (b) vector boson fusion, (c) Higgs--strahlung and (d) associated production with top quark pairs (one of the diagrams).}
\label{fig:prodiagrams}
\end{center}
\vspace*{-5mm}
\end{figure}

At hadron colliders, there are four main channels for the production of the SM Higgs boson~\cite{Tome1}, whose Feynman diagrams are shown in Fig.~\ref{fig:prodiagrams}:
\bea
{\rm gluon~gluon~fusion}: & & gg\to H\, , \nonumber \\
{\rm vector~boson~fusion}: & & qq\to qq V^*V^*\to qq+H\, , \nonumber \\
{\rm associated~production~with}~V=W/Z: & & q\bar q\to V+H\, , \nonumber \\
{\rm associated~production~with~heavy~quarks}: & & gg,q\bar q\to Q\bar Q+H\, .
\label{eq:prodchannels}
\eea
There are in addition several mechanisms for Higgs pair production and production with a single top quark, which are of higher order in the electroweak coupling and will be discussed later on. The cross sections of these processes at proton colliders are displayed as a function of $\mH$ at $\sqrt s=8$ TeV in Fig.~\ref{fig:xsMH}. Gluon fusion dominates by an order of magnitude, followed by vector boson fusion and Higgs--strahlung, while $t\bar tH$ production is an order of magnitude smaller, becomes  important at higher energies. In the following, we simply present the LO expressions of these processes and summarize the impact of the higher--order corrections, both those that were known at the time of the discovery and those that have been calculated since then. Complementary details can be found in \S I.3. 

\begin{figure}[!h]
\begin{center}
\includegraphics[width=0.8\textwidth]{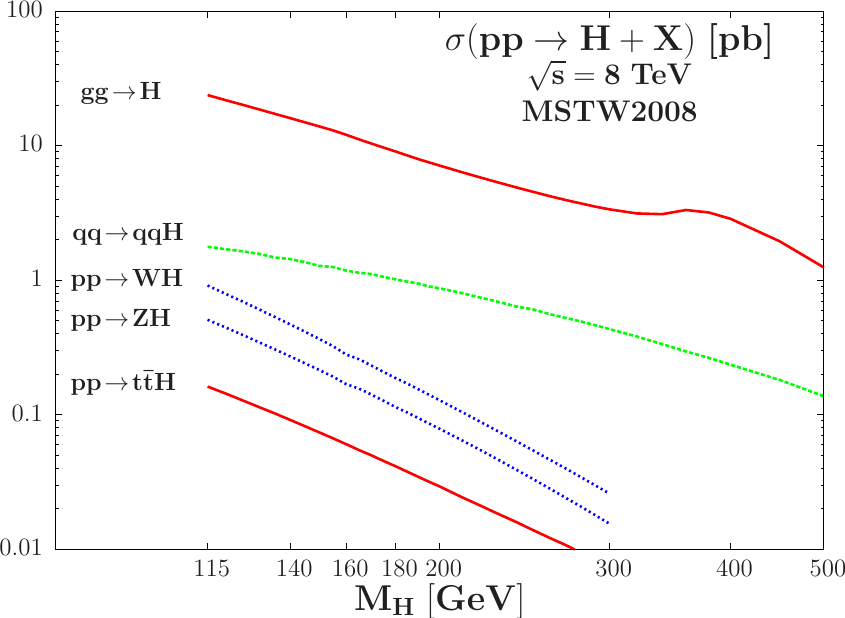}
\end{center}
\vspace*{-4mm}
\caption[]{The total cross sections for Higgs production at the LHC 
with $\sqrt s=8$ TeV as a function of the Higgs mass; from Ref.~\cite{Baglio:2010ae}. The higher order corrections,   as known in 2011 and as calculated in Ref.~\cite{Spira:1997dg}, are included.}
\vspace*{-4mm}
\label{pp-H-TeV}
\end{figure}

\underline{The gluon fusion process.} 

The process $gg\to H$~\cite{Georgi:1977gs} is mediated by triangular loops of heavy quarks. At LO, the partonic cross section can be expressed in terms of the gluonic width
\begin{eqnarray}
\hat\sigma_{\rm LO} (gg \to H) & = & \sigma_0^H \mH^2 \, \delta
(\hat s -\mH^2)  = \frac{\pi^2}{8 \mH} \Gamma_{\rm LO} (H \to gg) \, \delta (\hat s -\mH^2) \, , 
\end{eqnarray}
$\hat{s}$ being the squared $gg$ invariant mass and the gluonic width has been given in eq.~(\ref{eq:Gammagg}). Inserting the latter expressions in the equation above, one finds \cite{Georgi:1977gs}
\begin{equation}
\sigma_0^H = \frac{G_F\alpha_{s}^{2}(\mu_R^2)}{288 \sqrt{2}\pi} \
\left| \, \frac{3}{4} \sum_{Q} A_{1/2}^H (\tau_{Q}) \, \right|^{2} \, ,
\end{equation}
where the form factors $A_{1/2}^H (\tau_Q)$ with $\tau_Q = \mH^2/4m_Q^2$  have been given in eq.~(\ref{eq:formfactors}) and are normalized such that for $m_Q \gg  \mH$, they reach the value $\frac{4}{3}$. The proton--proton cross section at LO in the narrow--width 
approximation reads
\begin{equation}
\sigma_{\rm LO}(pp\to H) = \sigma_0^H \tau_H \frac{d{\cal L}^{gg}}{d\tau_H}
\ \ {\rm with} \ 
\frac{d{\cal L}^{gg}}{d\tau} = \int_\tau^1 \frac{dx}{x}~g(x,\mu_F^2)
g(\tau /x,\mu_F^2) \, , 
\end{equation}
where the Drell--Yan variable is defined as usual by $\tau_H = M^2_H/s$ with 
$\sqrt s$ the collider energy. 

As noted earlier,  in the SM, the top quark loop contribution is by far dominant, the bottom quark contribution entering mainly through its interference with the top quark one: for $M_H=125$ GeV, it reduces the rate by about 6\% to 10\% depending on which $b$--quark mass is used, the scheme dependence being part of the theoretical uncertainty~\cite{YR4}. The process is subject to extremely large QCD corrections. 

The NLO corrections were computed in the nineties, both in the limit of a heavy top quark~\cite{Dawson:1990zj,Djouadi:1991tka} and with the exact dependence on the top and bottom quark masses~\cite{GraudenzSpiraZerwas,Spira:1995rr}. It was shown that the effective field theory in which the top quark is integrated out~\cite{Ellis:1975ap,Shifman:1979eb} is a very good approximation for $\mH\lsim2m_t$, provided that the LO cross section is computed with the full quark mass dependence. The NLO corrections increase the cross section by about 100\% at the LHC. The NNLO corrections, computed in the years 2000 in the heavy--top limit~\cite{ggHNNLO,ggHNNLO_2,ggHNNLO_3}, further increase it by about 25\%; the subleading terms in the $1/m_t$ expansion at NNLO showed that this approximation is accurate to better than 1\% for $\mH\lsim300$ GeV~\cite{Marzani,HarlanderOzeren,PakRogalSteinhauser}. The resummation of soft--gluon emission to NNLL accuracy, matched to the NNLO result~\cite{CataniNNLL,Kramer:1996iq,Ball:2013bra,Catani:2014uta,Bonvini:2016frm}, increased the cross section by a further 9\% at 7 TeV and became the reference prediction for many years, its effect being consistent with the soft contributions at N$^3$LO~\cite{MochVogt,Das:2020adl}. The two--loop electroweak corrections~\cite{Djouadi:1994ge,Aglietti:2004nj,Degrassi:2004mx,Actis:2008ug} depend strongly on $\mH$, from about $+5\%$ at 120 GeV to $-2\%$ at 300 GeV, and the mixed QCD--electroweak corrections are  at the 1\% level~\cite{AnastasiouBoughezalPetriello,Bonetti:2017ovy,Anastasiou:2018adr,Becchetti:2020wof}.

Since the Higgs discovery, the gluon--fusion cross section has been computed at N$^3$LO in QCD in the heavy--top limit~\cite{ggHN3LO,ggHN3LO_2,Dulat:2018rbf}: the perturbative series stabilizes, with a moderate N$^3$LO correction, of a few percent, and a much reduced scale dependence. The exact top--quark mass dependence has been included at NNLO, where it shifts the cross section by only $-0.3\%$, removing one of the main sources of uncertainty~\cite{ggHmtNNLO,Davies:2019nho,Czakon:2020vql,Czakon:2023kqm}, and the mixed QCD--electroweak corrections have been computed exactly~\cite{Spira2017}. 

We should note that in extensions of the SM, the top--quark loop might not provide the leading contribution and, in fact, the bottom quark loop is dominant in large areas of the parameter space of the extensions in which the Higgs--$b\bar b$ couplings are enhanced. In this case, the cross section involve logarithmic corrections  of ${\cal O}(\log(m_b^2/M_H^2)$ which can be extremely large. One cannot use anymore the infinite loop mass approximation to calculate the higher order terms.  The QCD corrections can be thus included only to NLO for which they are known when keeping the exact $m_q$ dependence \cite{Spira:1995rr}. At LHC, the $K$--factors  are much smaller, $K_{\rm NLO}^{\rm b\!-\!loop} \approx 1.2$, than in the case of the top quark loop, $K_{\rm NNLO}^{\rm t\!-\!loop} \approx 2$.

\underline{The vector boson fusion process.} 

In the vector boson fusion (VBF) process $qq\to qqH$, the Higgs boson is radiated off a $W$ or $Z$ boson exchanged between two quark lines, and is accompanied by two hard jets emitted preferentially in the forward and backward directions \cite{Cahn:1983ip,Altarelli:1987ue,Kilian:1995tr}. The differential distribution of the partonic process $q_1q_2\to  q_3q_4 H$ can be written at LO, in terms of the energy $E_H$ and momentum $p_H=\sqrt{E_H^2-M_H^2}$ of the Higgs boson and
the scattering angle $\theta$, as \cite{Kilian:1995tr}
\beq
\frac{ {\rm d}\hat{\sigma}_{\rm LO} } {{\rm d}E_H {\rm d}\cos \theta } = 
\frac{G_F^3 M_V^8}{9 \sqrt2\,\pi^3 \hat s}\, \frac{p_H}{32s_1 s_2 r}\bigg[ C_+ {\cal A}_+ + C_- {\cal A}_- \bigg] \, , 
\label{Hqq:Edistr}
\eeq
where, in terms of the reduced $Vff$ couplings given in section 1.1.1,  
\bea 
&&C_\pm= (\hat v_{q_1}^2 + \hat a_{q_1}^2) ( \hat v_{q_3}^2+ \hat a_{q_3}^2) 
\pm 4 \hat v_{q_1} \hat a_{q_1} \hat v_{q_3} \hat a_{q_3}  \, , \quad \quad \\
{\cal A}_+ &=& (h_1+1)(h_2+1) \left[ \frac{2}{h_1^2-1} + \frac{2}{h_2^2-1} - \frac{6s_\chi^2}{r} + \left(\frac{3t_1t_2}{r}-c_\chi \right)
\frac{\ell}{\sqrt{r}}\right] \nonumber\\
&& \hspace*{2.5cm} - \left[ \frac{2t_1}{h_2-1} + \frac{2t_2}{h_1-1}
                + \left(t_1+t_2+s_\chi^2\right)
                \frac{\ell}{\sqrt{r}}\right] \, , \nonumber \\
{\cal A}_- &=& 	2(1 - c_\chi) \left[ \frac{2}{h_1^2-1} + \frac{2}{h_2^2-1} - \frac{6s_\chi^2}{r}  + \left(\frac{3t_1t_2}{r}-c_\chi\right)
          \frac{\ell}{\sqrt{r}}\right]		\, . 
\label{pp:VVHH}
\eea		
In these equations, we have used the following variables and abbreviations
\bea
&& \epsilon_\nu = \sqrt{\hat s} - E_H\, , \quad s_\nu = \epsilon_\nu^2 - p_H^2\, , \quad s_{1,2} = \sqrt{\hat s}\,(\epsilon_\nu\pm p_H \cos\theta)\, , \nonumber \\
&& h_{1,2} = 1 + \frac{2M_V^2}{s_{1,2}}\, , \quad t_{1,2} = h_{1,2} + c_\chi h_{2,1}\, , \quad c_\chi = 1 - \frac{2 \hat s s_\nu}{s_1s_2} = 1 - s_\chi^2\, , \nonumber \\
&& r = h_1^2 + h_2^2 + 2c_\chi h_1h_2 - s_\chi^2\, , \quad \ell = \log\frac{h_1h_2 + c_\chi + \sqrt{r}}{h_1h_2 + c_\chi - \sqrt{r}}\, .
\label{pp:VVHabrev}
\eea	
To derive the partonic total cross section, $\hat{\sigma}_{\rm LO}(qq \to qq  H)$, the differential cross section needs to be integrated over $ -1< \cos \theta <1$ and $M_H < E_H < {\sqrt{\hat s}}/{2} \times (1+{M_H^2}/{\hat s})$. Summing over the contributing partons, including both the $WW$ and $ZZ$ fusion channels and folding with the parton luminosities, one obtains the  total hadronic cross section $\sigma(pp \to qq V^* V^* \to qq H)$ at leading order. The central scale in the  process is usually chosen to be $\mu_0 = Q^*_V$, the momentum transfer of the  fusing vector bosons. 

Note that the cross section takes a simple form in the effective longitudinal vector--boson approximation, valid at high energies, where one simply needs to calculate the rate for the process $V_L V_L \to H$ and fold it with the $V_LV_L$ luminosity; one then obtains \cite{Cahn:1983ip}:  
\beq
\hat{\sigma}_{\rm LO} (qq \to qq H) \simeq \frac{G_F^3 M_V^4}{128 \sqrt{2} \pi^3} (C_+ + C_-)  \left[ \left( 1+ \frac{M_H^2}{\hat s} \right) \log \frac{ \hat s}{M_{H}^2} \!-\!2 \left( 1\!-\! \frac{M_{H}^2}{ \hat s} \right) \right] \, .
\label{Hqq-EWA}
\eeq

Coming to higher orders, Higgs production with two jets receives a contribution from gluon fusion, which interferes with VBF from ${\cal O}(\alpha_s^2)$, and it interferes already at LO with $VH$ production (to be discussed below) with $V\to jj$, but these effects are below the percent level and the VBF process can be defined by appropriate kinematical cuts~\cite{CiccoliniDennerDittmaier,CiccoliniDennerDittmaier_2,Andersen:2006ag,Andersen:2007mp}.
 
 The NLO QCD corrections, first computed in the structure--function approach~\cite{Han:1992hr,Figy:2003nv,Spira:1997dg,Djouadi:1999ht} and later for differential distributions~\cite{Figy:2003nv,Berger:2004pca}, increase the cross section by 5--10\%, and the NLO electroweak corrections~\cite{CiccoliniDennerDittmaier,CiccoliniDennerDittmaier_2,Denner:2014cla}, which are negative, shift it by about $-5\%$. The gluon--induced terms are below 1\%~\cite{HarlanderVollingaWeber}, and the NNLO QCD corrections in the structure--function approach~\cite{Bolzoni:2010xr} are very small for the inclusive cross section but reduce the scale uncertainty to about 2\%; they can be larger for the cross section with cuts and for the distributions~\cite{Cacciari:2015jma,Cruz-Martinez:2018rod,Liu:2019tuy,Dreyer:2020urf,Asteriadis:2021gpd,Jager:2022hnu,Gates:2023iiv}. 
   Since the Higgs discovery, the N$^3$LO corrections have been computed in the structure--function approach~\cite{VBFN3LO}; they are at the per--mille level, and the non--factorizable corrections, which are not included in this approach, have been estimated to be at the percent level.

\underline{The Higgs--strahlung processes.} 

The associated Higgs production with a vector boson $V$ proceeds through the $s$--channel exchange of a virtual $W$ or $Z$ boson, and its partonic cross section at LO is given by~\cite{Glashow:1978ab}
\beq
\hat\sigma_{\rm LO}(q\bar q\to VH)=\frac{G_F^2M_V^4}{288\pi\hat s}\,(\hat v_q^2+\hat a_q^2)\,\lambda^{1/2}(M_V^2,\mH^2;\hat s)\,\frac{\lambda(M_V^2,\mH^2;\hat s)+12M_V^2/\hat s}{(1-M_V^2/\hat s)^2},
\label{sigma-HV}
\eeq
where $\lambda(x,y;z)=(1-x/z-y/z)^2-4xy/z^2$ is the two--body phase--space function and $\hat v_q,\hat a_q$ are the reduced $Vqq$ couplings given again in section 1.1.1. The hadronic cross section is obtained after convolution with the parton densities summed over all contributing partons
\beq
\sigma_{\rm LO} ( pp \to V H)  = \int_{\tau_0}^1  {\rm d}\tau \,
\sum_{q,\bar{q}} \, \frac{ {\rm d} {\cal L}^{q \bar{q}} }{ {\rm d} \tau}
\, {\hat \sigma}_{\rm LO} (\hat{s}= \tau s) \, , 
\eeq
where $\tau_0= (M_V+M_H)^2/s$ and $s$ the total hadronic c.m. energy;
the parton luminosity is defined in terms of the parton densities $q_i(x_i,
\mu_F^2)$ defined at a factorization scale $\mu_F$, by  
\beq
\sum_{q,\bar{q}} \frac{ {\rm d} {\cal L}^{q \bar{q}} }{ {\rm d} \tau } =
\sum_{q_1,\bar{q}_2}   \int_{\tau}^1 \frac{{\rm d} x}{x} \, \left[ q_1 (x, 
\mu_F^2) \, \bar{q}_2 (\tau/x, \mu_F^2)  \right] .
\eeq
At LO, the process is in fact  the Drell--Yan process for producing a  vector boson with $q^2 \neq M_V^2$, which splits into a real $V$ and  Higgs, with  a distribution at LO of the form 
\beq
\hat{\sigma} (q\bar{q} \to  H V) =  \hat \sigma (q\bar{q} \to V^*) 
\times  {\rm d} \Gamma / {\rm d}q^2 (V^* \to H V) \, . 
\label{DY-factor}
\eeq
This makes that up to NLO, the QCD corrections are those of the Drell--Yan process~\cite{Han:1991ia}. At NLO, they increase the rate by about 30\% when the renormalization and factorization scales are set at the invariant mass of the $VH$ system. 
At NNLO, the corrections to $WH$ production are still essentially of the Drell--Yan type~\cite{HambergvanNeervenMatsuura,Brein:2012ne} and increase the rate by up to 3\% at the LHC~\cite{Brein:2003wg}. For $ZH$ production, the gluon--initiated subprocess $gg\to ZH$, mediated by quark loops, contributes at NNLO and increases the rate by up to 10\% at the LHC~\cite{Brein:2003wg}; its NLO corrections were estimated in the heavy--top limit~\cite{AltenkampZH,Dicus:1988yh,Kniehl:1990iva,Harlander:2014wda,Hespel:2015zea,Goncalves:2015mfa,Hasselhuhn:2016rqt,Alasfar:2021ppe,Wang:2021rxu,Chen:2022rua,Degrassi:2022mro,Davies:2025ggZH,Das:2025ggZH}. Additional NNLO contributions in which the Higgs boson is radiated off a heavy quark loop amount to 1--3\%~\cite{Brein:2011vx}. The NLO electroweak corrections decrease the cross sections by 5--10\%~\cite{Ciccolini:2003jy,Denner:2011id,Granata:2017iod}. 

   Since the Higgs discovery, the Drell--Yan--like part of the $q\bar q \to HV$ cross section has been computed at N$^3$LO~\cite{VHN3LO,Kumar:2014uwa}, and the $gg\to ZH$ process at NLO with the full top--quark mass dependence. The scale variation is presently at the percent level, dominated by the $gg\to ZH$ component~\cite{LHCHWG136}.~\cite{ggHN3LO,Anastasiou:2016cez,ggHN3LO_2}

\underline{Associated production with heavy quarks.} 

Associated Higgs production with top quark pairs proceeds through $gg$ fusion and $q\bar q$ annihilation, $gg,q\bar q\to t\bar tH$, with the Higgs boson radiated from the top quark lines~\cite{Kunszt:1984ri,Raitio:1978pt,Ng:1983jm}. The process is directly proportional to the square of the top Yukawa coupling. Already at LO, it is a complicated three--body process, and the calculation of its NLO QCD corrections was a real challenge, met in Refs.~\cite{BeenakkerttH,BeenakkerttH_2,ReinaDawsonttH,ReinaDawsonttH_2}; the corrections are moderate, about $+20\%$ at the LHC for a central scale $\mu_0=\frac12\mH+m_t$, but they reduce the scale uncertainty from a factor of two at LO to 10--20\%. The NLO electroweak corrections and the resummation of soft--gluon effects have been added later \cite{Frixione:2015zaa,Zhang:2014gcy,Kulesza:2015vda,Broggio:2015lya,Frixione:2014qaa}. 

Since the discovery, the NNLO QCD corrections have been computed, the first ones for a $2\to3$ process with massive colored particles, with the finite part of the two--loop amplitudes approximated~\cite{ttHNNLO}; matched with NNLL resummation and combined with the electroweak corrections \cite{Kulesza:2017ukk,Broggio:2015lya,Frixione:2015zaa,Balsach:2025ttH},  leading to a rate that under control at the percent level. 

Associated Higgs production with bottom quark pairs, $gg,q\bar q\to b\bar bH$,  has a rather different behavior. In the SM, it is small because of the small bottom Yukawa coupling, but it becomes important in extensions of the Higgs sector in which this coupling is enhanced. The NLO QCD corrections in this four--flavor scheme turn out to be very large as a result of the logarithms generated by the integration over the transverse momenta of the final bottom quarks. These logarithms can be resummed by considering the bottom quark as a massless parton, using the evolution of the bottom quark PDF~\cite{Altarelli:1977zs}. In this five--flavor scheme, the process to be considered at LO is simply $b\bar b\to H$~\cite{Dicus:1988cx,Barnett:1987jw} whose cross section at this order, given in terms of $\hat \tau= M_H^2/\hat s$, is simply 
\bea
b\bar b \to H :  \quad \hat \sigma_{\rm LO} (\hat \tau) &=&  \frac{\pi}{6} \, \frac{\bar m_b^2(\mu_R)}{v^2\,\mH^2} \, \delta(1-\hat \tau) \, . 
\eea
If one requires a high--$p_T$ final state $b$ quark, the QCD  corrections need
to be included, with the NNLO QCD corrections leading us back to the process
$gg\to b \bar{b} H$~\cite{Harlander:2003ai,Dawson:2003kb,Wiesemann:2014ioa,Deutschmann:2018avk,Pagani:2020rsg,Manzoni:2023qaf,Badger:2024awe,Biello:2024vdh}. When choosing $\mu_0 = \frac14 M_H$
for the factorization scale and if the running bottom mass at the scale of the
Higgs mass is used, the perturbative series converges rapidly.~\cite{ggHNNLO,ggHNNLO_2,ggHNNLO_3}

Both schemes were consistently matched before the discovery, and the cross section in the five--flavor scheme has since been computed at N$^3$LO~\cite{bbHN3LO,bbHN3LO_2,Harlander:2011aa,Forte:2015hba,Bonvini:2016fgf,Cal:2023mib,Das:2024pac}. 

\underline{Higher order processes}.

Besides the four main channels, the Higgs boson can be produced in a number of processes with smaller rates which, at high luminosities, give access to additional couplings. A first one is the production in association with a single top quark, which is linear in the top quark Yukawa coupling and thus probes its sign. It occurs in the subprocesses $q\bar q' \to W^* \to tbH$ ($s$--channel), $qb \to tq'H$ (via $t$--channel $W^*$ exchange) and $gb \to tHW$, and has a smaller cross section than $pp\to t\bar tH$, as the rate is further suppressed in the SM by a destructive interference between the diagrams in which the Higgs boson is emitted from the top quark and from the $W$ boson. At $\sqrt s=13$ TeV, $\sigma(tHq)\approx 74$ fb and $\sigma(tHW)\approx 15$ fb, about six times less than $\sigma(t\bar tH)\approx 507$ fb~\cite{YR4,Demartin:2015uha,Pagani:2020mjb}. Since the process measures the interference between the top Yukawa and the $HWW$ couplings, it is sensitive to their relative sign: for $\kappa_t=-1$, the interference becomes constructive and the $tHq$ rate is enhanced by an order of magnitude, a possibility which is strongly disfavored by the LHC data~\cite{ATLASNature,CMSNature}. 

\begin{figure}[!h]
\vspace*{-.1mm}
\centering
\includegraphics[width=0.49\textwidth]{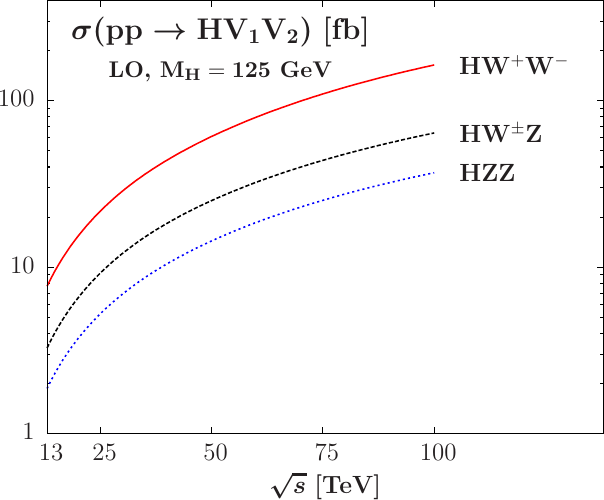}\hfill
\includegraphics[width=0.49\textwidth]{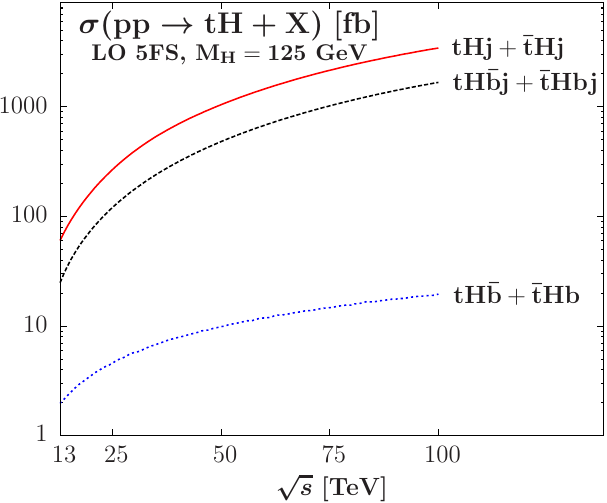}
\vspace*{-1mm}
\caption{The LO cross sections for Higgs production in association with two gauge bosons, $pp\to HW^+W^-, HW^\pm Z, HZZ$ (left), and with a single top quark, $q\bar q'\to tbH$, $qb\to tq'H$ and $gb\to tHW$ (right), as a function of the c.m.\ energy for $M_H=125$ GeV~\cite{Baglio:2015wcg}.}
\label{fig:tH-HVV}
\vspace*{-1mm}
\end{figure}

A second class is the production of the Higgs boson in association with two gauge bosons, $pp\to HW^+W^-, HW^\pm Z$ and $HZZ$, which proceeds mainly through $q\bar q$ annihilation and involves the $HVV$ and $HHVV$ couplings as well as the quartic gauge couplings; at $\sqrt s=14$ TeV, the LO cross sections are 8.7, 3.7 and 2.1 fb, respectively~\cite{Baglio:2015wcg}, so that these processes are accessible only at the HL--LHC and higher energy colliders. The cross sections of both classes of processes are displayed in Fig.~\ref{fig:tH-HVV} as a function of the c.m.\ energy; they increase by one to two orders of magnitude between 14 and 100 TeV~\cite{Baglio:2015wcg}.

Other processes with smaller rates can also be exploited. The loop--induced gluon--fusion process $gg\to ZH$, mediated by top quark loops, contributes about 14\% of the $ZH$ cross section at $\sqrt s=13$ TeV, 0.12 pb out of 0.88 pb, and a larger fraction at high transverse momenta; it is sensitive to the sign and magnitude of the top Yukawa coupling relative to the $HZZ$ one~\cite{YR4}. The production of the Higgs boson with one or more jets at large transverse momentum resolves the structure of the $ggH$ loop and allows one to separate the contribution of the top quark from that of possible new heavy colored particles, while vector boson fusion with additional jets and the production in association with a photon or a $Z$ boson in VBF provide further handles on the $HVV$ couplings. 

Finally, the production of Higgs boson pairs, which is of utmost importance as it probes the trilinear Higgs self--coupling, will be discussed in \S\ref{sec:1.3.4}.

\clearpage
\subsubsection{Pre-LHC Higgs searches}
\label{sec:preLHC}

Before discussing the Higgs searches at the LHC, {\it per se}, let us first summarize the experimental knowledge that we had on the SM Higgs boson before its discovery and the previous searches which have  been conducted to find it. 

 The first systematic searches for the Higgs boson were performed at the $e^+e^-$ collider LEP at CERN~\cite{LEPHiggs,Carena:1996bj}. In the first phase, LEP1, with a c.m.\ energy $\sqrt s \approx M_Z$ where about $10^7$ $Z$ bosons have been produced, a Higgs boson with a mass below $\approx 60$ GeV has been excluded using in particular the rather clean process $Z \to HZ^* \to H\mu^+\mu^-$.  Since the invariant mass of the system recoiling against the lepton pair is simply $M_H$, the precise knowledge of the c.m. energy and the accurate measurement of the invariant mass and energy of the leptons allows an excellent resolution on the mass of the Higgs boson and sets a  limit that is independent of its decay modes; see Tome~I for details.   
 
\begin{figure}[!h]
\centering
\includegraphics[width=0.65\textwidth]{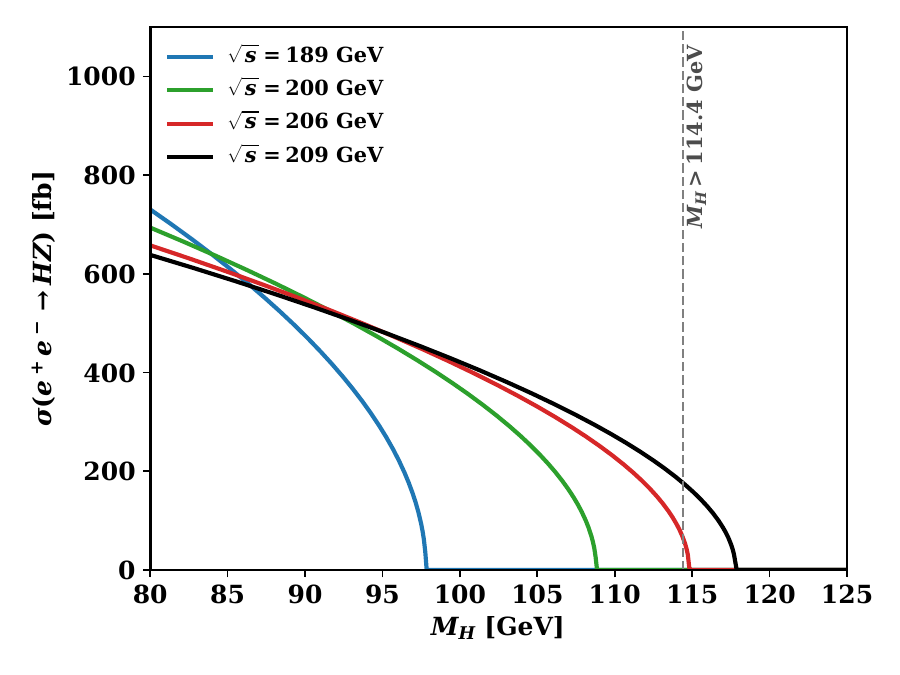}
\vspace*{-3mm}
\caption{The cross section for the Higgs--strahlung process $e^+e^-\to HZ$ as a function of $\mH$ at several LEP2 c.m.\ energies, at leading order and in the narrow $Z$ width approximation; the LEP2 lower limit on the Higgs mass is also indicated.}
\label{fig:LEPxs}
\vspace*{-3mm}
\end{figure}

 In its second phase, LEP2, the c.m.\ energy was raised in steps from 161 GeV in 1996 to 209 GeV in 2000, and the four LEP experiments collected a total of 2461 pb$^{-1}$ of data at energies between 189 and 209 GeV~\cite{LEPHiggs}. In this energy range, the Higgs boson is produced mainly in the Higgs--strahlung process $e^+e^-\to Z^*\to HZ$~\cite{Ellis:1975ap,LQT,IoffeKhoze,IoffeKhoze_2,IoffeKhoze_3,JonesPetcov,BerendsKleiss}, whose cross section is given by
 \beq 
\sigma(e^+e^-  \to ZH) = \frac{G_F^2 M_Z^4}{96 \pi s} (\hat{v}_e^2+\hat{a}_e^2) \ \lambda^{1/2} \frac{ \lambda+ 12M_Z^2/s}{(1-M_Z^2/s)^2} \, , 
\eeq
where, as usual, $\hat{a}_e=-1$ and $\hat{v}_e=-1+4s_W^2$ are the $Z$ charges  of the electron and $\lambda^{1/2}$ the two--particle phase--space  function, $\lambda=(1-M_H^2/s-M_Z^2/s)^2-4M_H^2M_Z^2/s^2$. The recoiling $Z$ boson in this
two--body reaction is mono--energetic, $E_Z = (s-M_H^2+M_Z^2)/ (2\sqrt{s})$, and the Higgs mass can be derived from the energy of the $Z$ boson, $M_H^2 =s -2\sqrt{s} E_Z +M_Z^2$, if the initial $e^+$ and $e^-$ beam energies  are precisely known. In principle, in $e^+e^-$ collisions, the $WW$ and $ZZ$ fusion processes leading to $e^+e^- \to H \bar \nu \nu$ and $e^+e^- \to He^+e^-$, also occur but at LEP energies, they give only small contributions. The cross section of the Higgs--strahlung process is shown in Fig.~\ref{fig:LEPxs} for several LEP2 energies. It  is of the order of a few hundred fb for Higgs masses well below the kinematical limit, but it drops rapidly to zero when $\mH$ approaches $\sqrt s-M_Z$, the threshold for producing an on--shell $Z$ boson together with the Higgs boson. With about 100 pb$^{-1}$ per experiment at the highest energies, only a handful of signal events could thus be expected for $\mH\approx115$ GeV, and the reach of LEP2 was essentially fixed by its maximal energy, $\mH\lsim\sqrt s-M_Z\approx115$--118 GeV.

For the masses relevant at LEP, the Higgs boson decays mostly into $b\bar b$ pairs, with a branching ratio of about 75\%, the remaining decays being into $\tau\tau$, $c\bar c$, $gg$ and $WW^*$. The searches were therefore based on the topologies $(H\to b\bar b)(Z\to q\bar q)$, which gives four jets, $(H\to b\bar b)(Z\to\nu\bar\nu)$, with two $b$ jets and missing energy, $(H\to b\bar b)(Z\to\ell^+\ell^-)$ and the final states with $\tau$ leptons, $b$--quark tagging being essential to reduce the backgrounds from $WW$ and $ZZ$ pair production and from QCD processes. The results of the four experiments were combined by the LEP Higgs Working Group, using as test statistic the ratio of the likelihoods for the signal--plus--background and background--only hypotheses~\cite{LEPHiggs}.

\begin{figure}[!h]
\centering
\vspace*{-5mm}
\begin{minipage}[c]{0.45\textwidth}\centering\includegraphics[width=\textwidth]{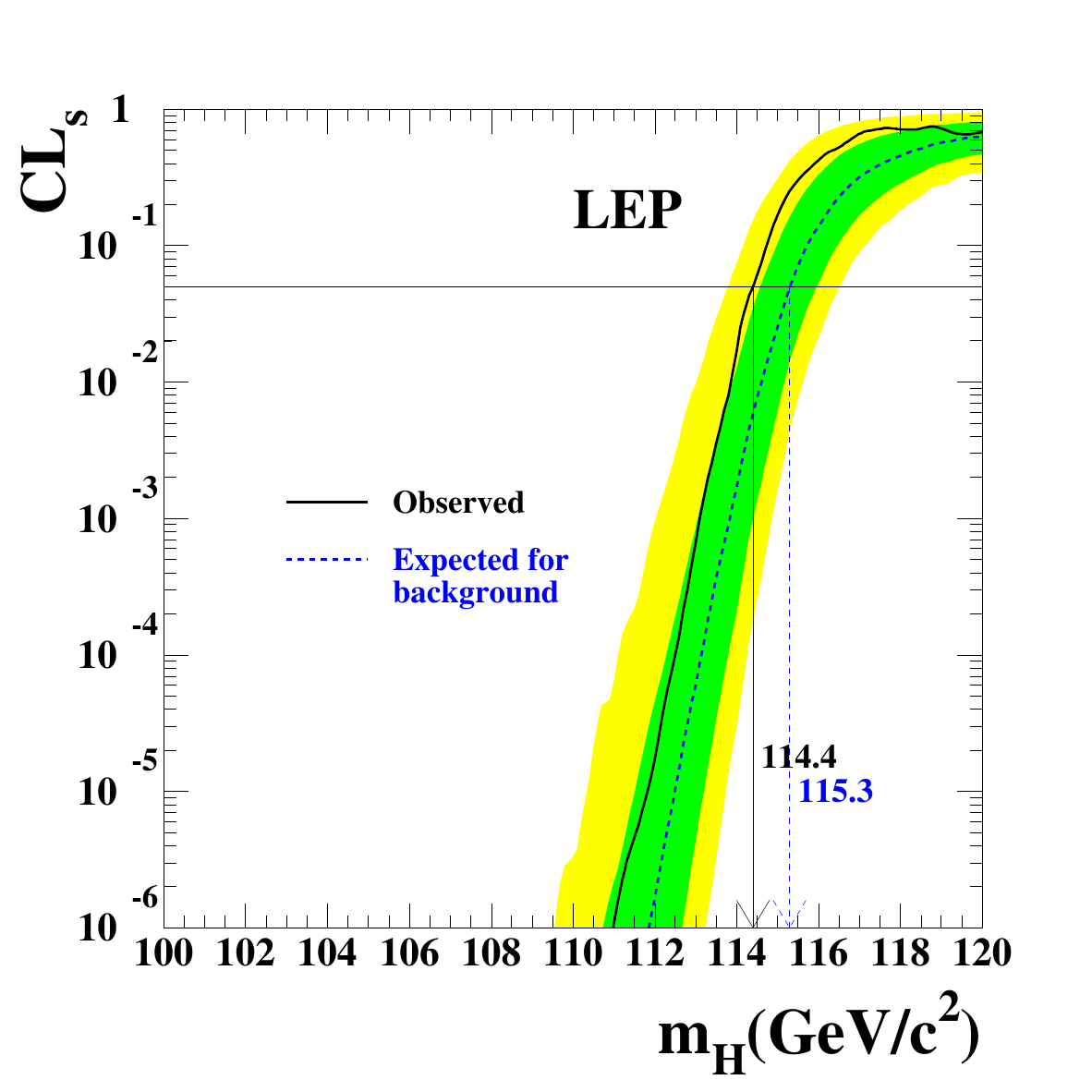}\end{minipage}\hspace*{4mm}
\begin{minipage}[c]{0.45\textwidth}\centering\includegraphics[width=\textwidth]{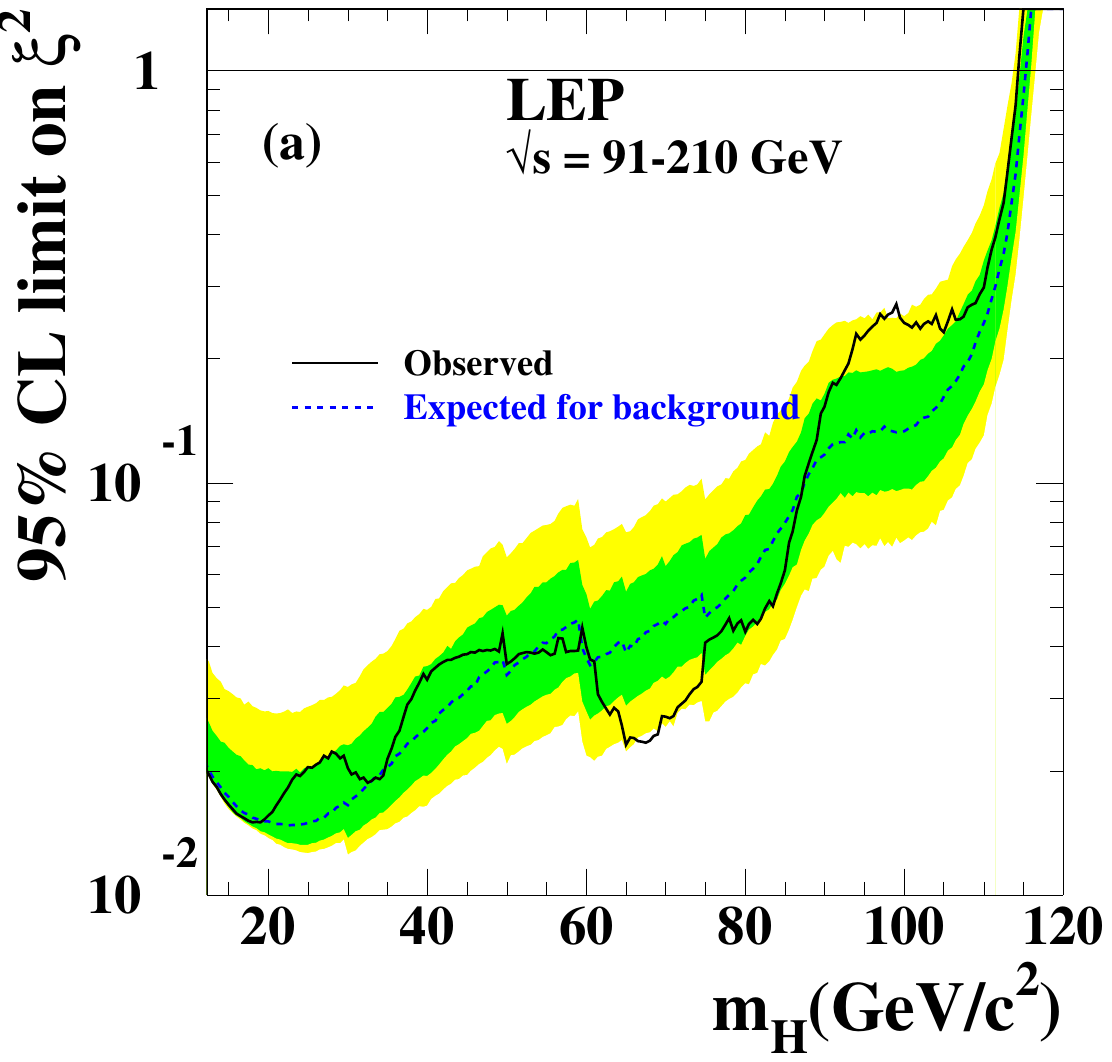}\end{minipage}
\caption{Left: the confidence level ${\rm CL_s}$ for the signal hypothesis as a function of $\mH$ from the combination of the four LEP experiments; the observed (solid) and expected (dashed) curves cross the 95\% CL line at 114.4 and 115.3 GeV, respectively~\cite{LEPHiggs}. Right: The 95\% CL upper bound on the ratio $\xi^2 = g_{HZZ}^2/g_{HZZ}^2|_{\rm SM}$ with the dark and light shaded bands around the median expected line correspond to the 68\% and 95\% probability bands, while the horizontal line corresponds to the SM coupling ~\cite{LEPHiggs}.} 
\label{fig:LEPlimit}
\end{figure}

The outcome of this combination is shown in the left panel of Fig.~\ref{fig:LEPlimit}, which displays the confidence level ${\rm CL_s}$ for the signal hypothesis as a function of $\mH$; a Higgs mass is excluded at 95\% CL when $CL_s<0.05$. The final result is the lower bound
\beq
\mH>114.4~{\rm GeV}~~{\rm at~95\%~CL}\, ,
\label{eq:LEPlimit}
\eeq
while the expected limit, in the absence of a signal, was higher, 115.3 GeV. The reason was an excess of four-jet events in the mass region around 115 GeV observed mainly in the ALEPH experiment, which caused much excitement in the last year of LEP operation and even led to a short extension of the LEP run. However, in the combination of the four experiments, the excess had a significance of only about 1.7$\sigma$, and LEP was stopped at the end of 2000 to allow the construction of the LHC. 

The data were also used to set upper limits on the $HZZ$ coupling relative to its SM value for Higgs masses below 115 GeV which, until now remain useful constraints on extended Higgs sectors in which a lighter Higgs has a reduced coupling to $Z$ bosons~\cite{LEPHiggs}. Such a constraint is shown in the right--hand side of Fig.~\ref{fig:LEPlimit} for a Higgs boson decaying as predicted by the SM. One can see that for small masses, the coupling should be strongly suppressed while 
for $M_H \sim 115$ GeV it could exceed unity. One notices an excess of events at a Higgs mass around 95--98 GeV. Although its local significance is only about $2.3\sigma$, this excess is haunting us until today: many beyond the SM advocates consider it as the first manifestation of a non standard Higgs boson.

\begin{figure}[!h]
\centering
\includegraphics[width=0.71\textwidth]{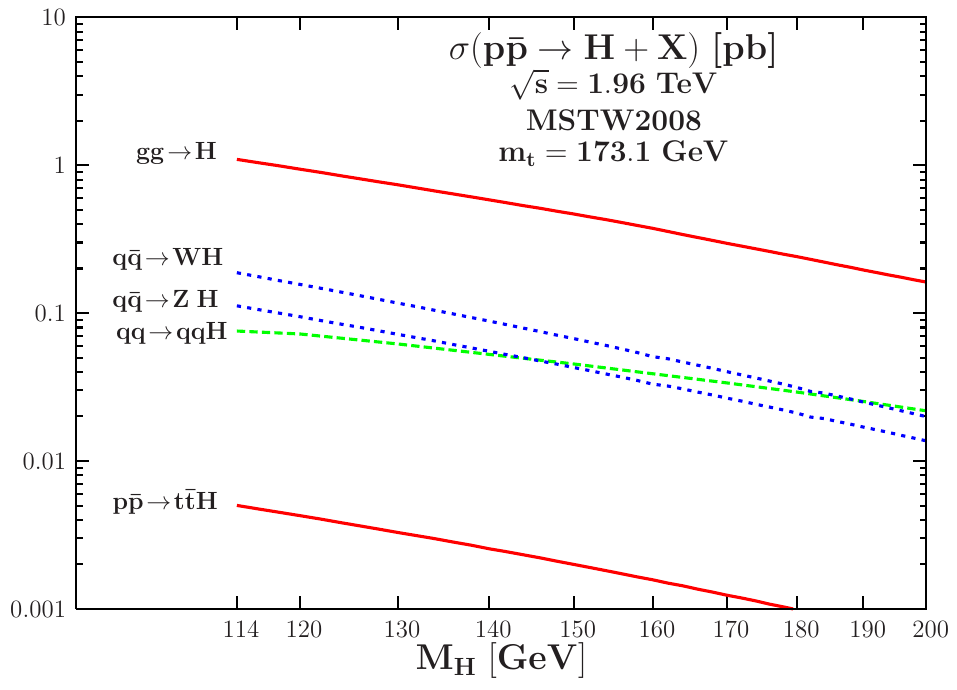}
\vspace*{-2mm}
\caption{The SM Higgs production cross sections at the Tevatron with $\sqrt s=1.96$ TeV as a function of $\mH$ in the main channels: gluon fusion, Higgs--strahlung with $W$ and $Z$ bosons, vector boson fusion and associated production with top quarks, with the MSTW2008 PDFs.}
\label{fig:Tevxs}
\vspace*{-4mm}
\end{figure}

After LEP, the search was continued at the Tevatron, the $p\bar p$ collider at Fermilab with a c.m~\cite{Tevatron-H}. energy $\sqrt s=1.96$ TeV, where the CDF and D0 experiments collected about 10 fb$^{-1}$ each during Run~II (2001--2011). At the Tevatron, the main production processes are essentially the same as the ones that we discussed in the LHC case in the previous section:  gluon fusion $gg\to H$, Higgs--strahlung $q\bar q\to WH,ZH$ and vector boson fusion $qq \to Hqq$. The cross sections are shown in Fig.~\ref{fig:Tevxs} as a function of $M_H$. For $\mH\approx115$ GeV, they are of the order of 1 pb, 0.1--0.2 pb and 0.1 pb, respectively.

For a light Higgs boson, decaying into $b\bar b$ pairs, the gluon--fusion signal is swamped by the QCD background, and the most sensitive channels are the Higgs--strahlung processes with the gauge boson decaying leptonically, $WH\to\ell\nu b\bar b$, $ZH\to\nu\bar\nu b\bar b$ and $ZH\to\ell^+\ell^-b\bar b$. For a heavier Higgs boson, the decay $H\to WW^*$ takes over (in particular in the region slightly above  $M_H=160$ GeV where the two-body channel $H\to WW$ is open and $H\to ZZ$ is closed),   
and the gluon--fusion process with $H\to WW^*\to\ell\nu\ell\nu$ becomes the most sensitive channel. The spin correlations between the charged leptons help to suppress the $WW$ continuum background. Many other subleading channels, with $\tau$ leptons, photons or multiple leptons in the final state, were also included in the experimental analyses.

\begin{figure}[!h]
\vspace*{-.8cm}
\centering
\hspace*{-1.cm}
\begin{minipage}[c]{0.6\textwidth}\centering\includegraphics[width=\textwidth]{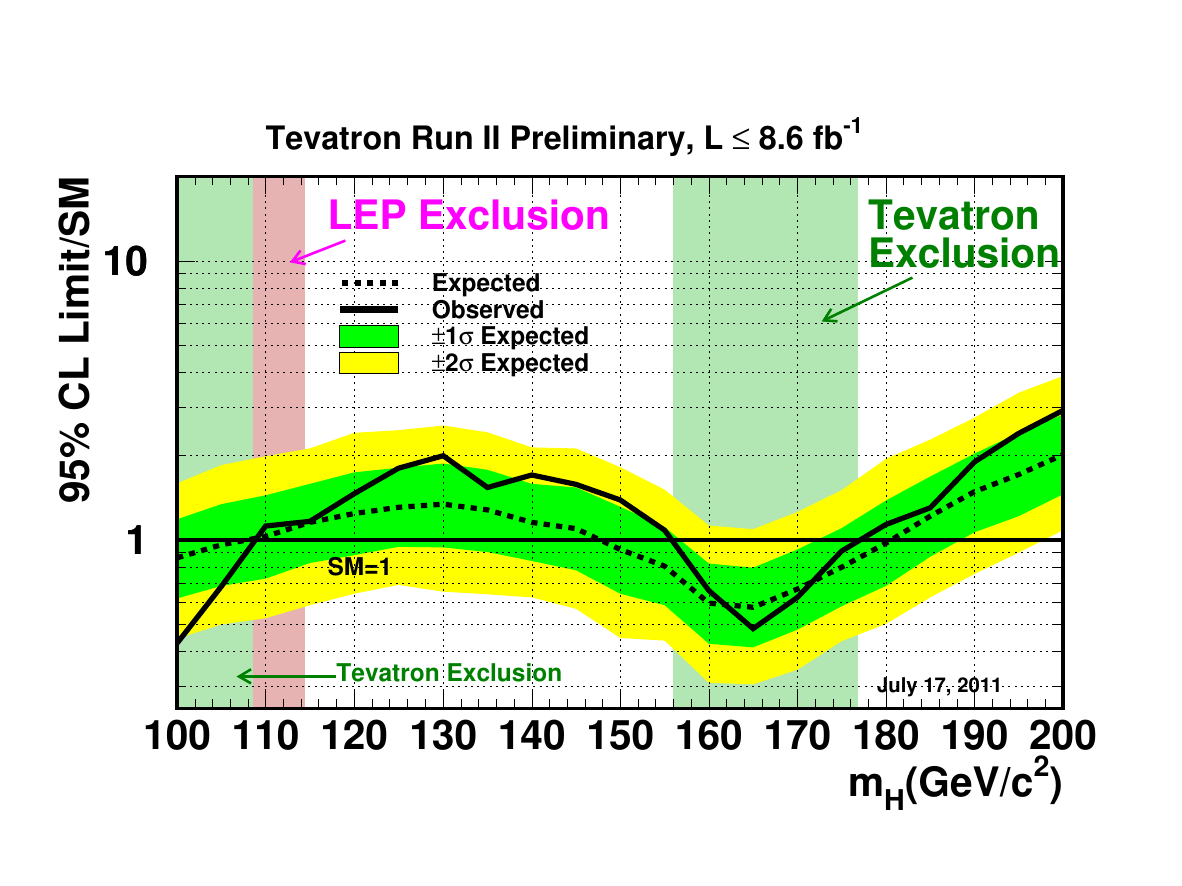}\end{minipage}\hspace*{-5mm}
\begin{minipage}[c]{0.45\textwidth}\centering\includegraphics[width=\textwidth]{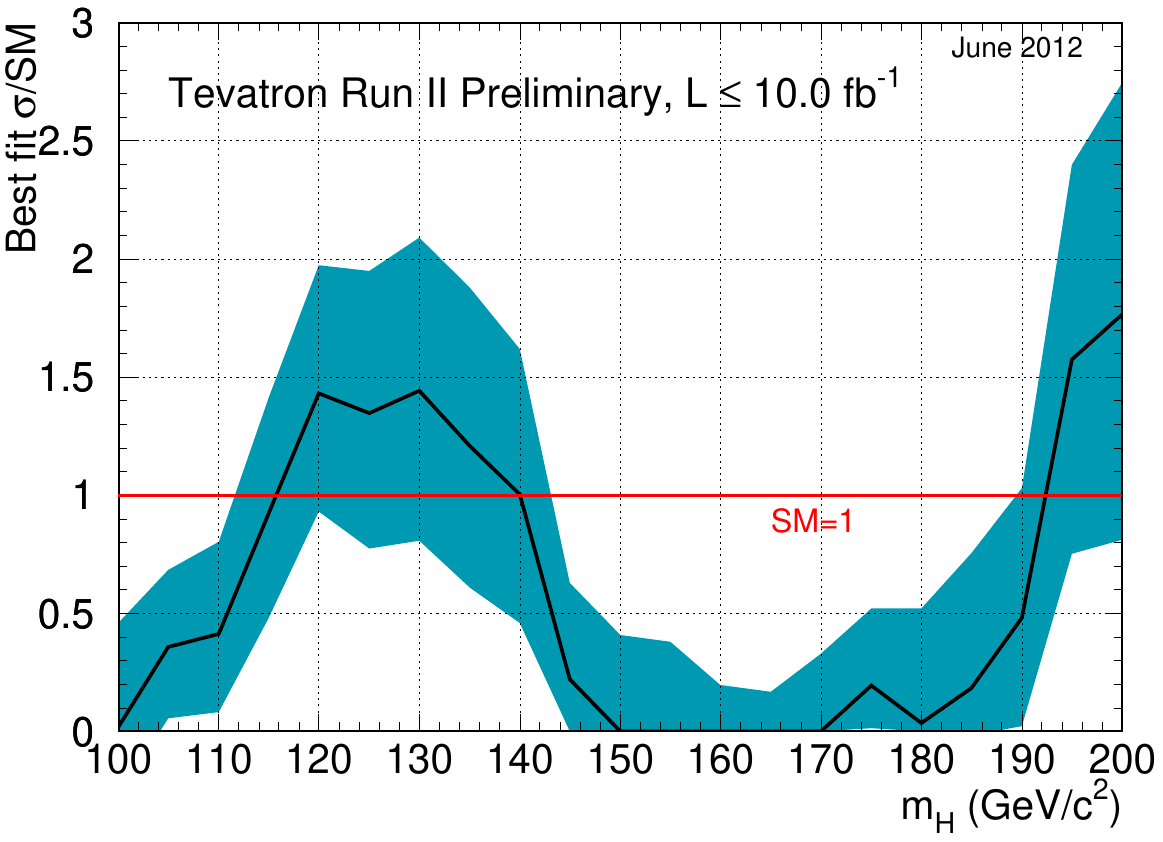}\end{minipage}
\vspace*{-.6cm}
\caption{Left: the observed and expected 95\% CL upper limits on the Higgs production cross section, relative to the SM prediction, from the combination of the CDF and D0 searches with up to 8.6 fb$^{-1}$ of data; the regions excluded by LEP and by the Tevatron are shaded~\cite{Tevatron2011}. Right: the best fit signal cross section of all CDF and D0 search channels combined shown as a ratio to the SM rate and a function of the tested $M_H$; the horizontal line at 1 represents the signal strength expected for the SM Higgs hypothesis while the blue band shows the 1 standard  uncertainty on the signal fit; from Ref.~\cite{TevatronHbb}.}
\label{fig:Tevatron-excl}
\vspace*{-2mm}
\end{figure}

The sensitivity of the Tevatron was limited by the small signal cross sections and the large backgrounds, and the experiments could only exclude a SM Higgs boson in the mass range in which its production cross section is the largest and the $H\to WW$ decay dominates. The combination of the CDF and D0 searches performed in the summer of 2011 with up to 8.6 fb$^{-1}$ of data~\cite{Tevatron2011}, shown in the left panel of Fig.~\ref{fig:Tevatron-excl}, excluded at 95\% CL the mass range $156~{\rm GeV}<\mH<177~{\rm GeV}$,  the expected exclusion being $148<\mH<180$ GeV. In the low mass range, the observed upper limits were close to the SM cross section, 1.17 times the SM prediction for $\mH=115$ GeV, and a small excess of about one standard deviation was observed in the range $125<\mH<155$ GeV. 

With the full data set, up to 10 fb$^{-1}$, the Tevatron experiments later (in fact two days before the announcement of the discovery by ATLAS and CMS) reported an excess of events of slightly less than three standard deviations in the $VH\to Vb\bar b$ channels for Higgs masses between 115 and 140 GeV~\cite{TevatronHbb}, see the right--hand side of Fig.~\ref{fig:Tevatron-excl}. This excess  was consistent with the Higgs boson that was discovered at the LHC two days later and, while coming too late, it provided the first evidence for the Higgs boson decay into $b$ quarks.

In addition to these direct searches, the Higgs mass was constrained indirectly by the high--precision electroweak measurements performed at LEP, SLC and the Tevatron, in which the Higgs boson contributes through its loop corrections to the $W$ and $Z$ boson self--energies~\cite{LEPEWWG,LEPEWWG_2,Gfitter2014}. The global fits of these data indicated, well before the discovery, that the Higgs boson should be light, with a preferred mass below about 160 GeV at 95\% CL, and, combined with the direct limits from LEP2 and the Tevatron, allowed range was narrowed to  window between 114 and about 160 GeV, precisely where the Higgs was eventually found. These indirect constraints, and their updates with the present data, will be discussed in \S\ref{sec:EWfit}.\vspace*{-2mm}


\clearpage
\subsection{The way to the Higgs discovery}

\subsubsection{The production and decay rates and their uncertainties}

In early 2010, a working group involving theorists and experimentalists from the ATLAS and CMS collaborations was formed with the mandate of delivering the most precise predictions for the decay branching ratios and the production cross sections at the LHC for Higgs bosons both in the SM and its minimal supersymmetric extension, the MSSM. Of particular interest and importance were the tools developed by theorists and used by experimental collaborations in this context. Although somewhat bureaucratic, the LHC Higgs cross section working group that we abbreviate here by LHCHWG, played (and plays until now) a major role in  collecting, assembling, disseminating and comparing results relevant to Higgs phenomenology. Another of its goals was to produce a minimal agreement in the community and facilitate the comparison and the combination of the results obtained by the various groups. It produced four important CERN reports, two before the Higgs discovery, ``Inclusive Observables'' in 2011 \cite{YR1} and ``Differential Distributions'' in 2012 \cite{YR2} and two other reports afterwards, ``Higgs Properties'' in 2013 \cite{YR3} and ``Deciphering the nature of the Higgs Sector'' in 2017 \cite{YR4}. A fifth report is under way \cite{YR5}. 

\begin{figure}[!h]
\vspace*{-2mm}
\begin{center}
\includegraphics[width=0.71\textwidth]{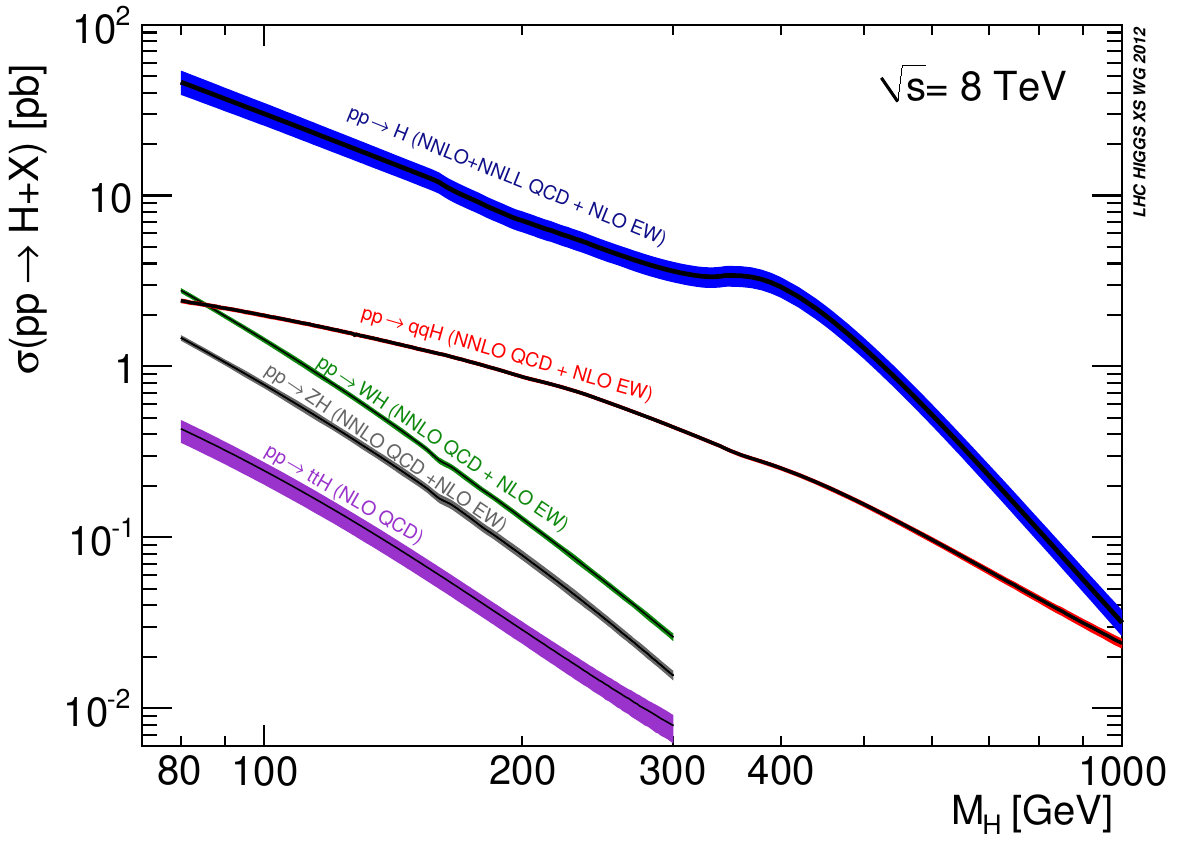}
\vspace*{-2mm}
\caption{Production cross sections of the SM Higgs boson in the main channels as a function of $\mH$ at the LHC with $\sqrt s=8$ TeV; from Refs.~\cite{YR3,YR4}.}
\label{fig:xsMH}
\end{center}
\vspace*{-5mm}
\end{figure}

A first duty of the LHCHWG was to produce the most precise and updated values of the production cross sections of the SM Higgs boson for the Higgs masses that were relevant before discovery and at the various energies at which the LHC was expected to operate~\cite{YR1,YR2,YR3,YR4}. An assessment on all the theoretical uncertainties that  affect these predictions was made. The total cross sections for the SM Higgs boson in the various channels are displayed in Fig.~\ref{fig:xsMH} as a function of $M_H$ for a c.m. energy $\sqrt s=8$ TeV, with the bands corresponding to the associated theoretical uncertainties. For a Higgs boson with a mass of $M_H=125$ GeV, the predicted cross sections again at a c.m. energy of 8 TeV, together with the separate scale and PDF+$\alpha_s$ uncertainties and their sum  are given in Table~\ref{tab:xs2012}.

\begin{table}[!h]
\begin{center}

\begin{minipage}[c]{0.56\textwidth}\centering
\hspace*{-5mm}
\renewcommand{\arraystretch}{1.62}
\begin{tabular}{|l|c|c|c|c|}\hline
process & $\sigma$ [pb] & scale & PDF+$\alpha_s$ & total \\ \hline
$gg\!\to\! H$ & 19.27 & $^{+7.2}_{-7.8}\%$ & $^{+7.5}_{-6.9}\%$ & $^{+10.4}_{-10.4}\%$ \\
$qq\!\to \!qqH$ & 1.578 & $\pm0.2\%$ & $^{+2.6}_{-2.8}\%$ & $^{+2.6}_{-2.8}\%$ \\
$q\bar q \!\to\! WH$ & 0.705 & $\pm1.0\%$ & $\pm2.3\%$ & $\pm2.5\%$ \\
$q\bar q\!\to \!ZH$ & 0.415 & $\pm3.1\%$ & $\pm2.5\%$ & $\pm4.0\%$ \\
$pp\!\to \! t\bar tH$ & 0.129 & $^{+3.8}_{-9.3}\%$ & $\pm8.1\%$ & $^{+8.9}_{-12.3}\%$ \\ \hline
\end{tabular}
\end{minipage}\hspace*{1mm}
\begin{minipage}[c]{0.38\textwidth}\centering
\renewcommand{\arraystretch}{1.08}
\begin{tabular}{|l|c|c|}\hline
channel & BR & total \\ \hline
$H\to b\bar b$ & $5.77\times10^{-1}$ & $^{+3.2}_{-3.3}\%$ \\
$H\to c\bar c$ & $2.91\times10^{-2}$ & $^{+12.2}_{-12.2}\%$ \\
$H\to \tau^+\tau^-$ & $6.32\times10^{-2}$ & $^{+5.7}_{-5.7}\%$ \\
$H\to gg$ & $8.57\times10^{-2}$ & $^{+10.2}_{-10.0}\%$ \\
$H\to WW^*$ & $2.15\times10^{-1}$ & $^{+4.3}_{-4.2}\%$ \\
$H\to ZZ^*$ & $2.64\times10^{-2}$ & $^{+4.3}_{-4.2}\%$ \\
$H\to \gamma\gamma$ & $2.28\times10^{-3}$ & $^{+5.0}_{-4.9}\%$ \\
$H\to Z\gamma$ & $1.54\times10^{-3}$ & $^{+9.0}_{-8.8}\%$ \\ \hline
\end{tabular}
\end{minipage}
\caption{Left: SM Higgs production cross sections at the LHC with $\sqrt s=8$ TeV, with their scale and PDF+$\alpha_s$ uncertainties; the total uncertainty is obtained by adding the two in quadrature~\cite{YR3}. Right: the SM Higgs decay branching ratios with their total (parametric and theoretical) uncertainties, as recommended by the LHCHWG in 2011, before the discovery~\cite{BRuncert,YR1}; the corresponding total Higgs width is $\Gamma_H=4.07$ MeV ($^{+4.0}_{-3.9}\%$). All numbers are for $\mH=125$ GeV.}
\label{tab:xs2012}
\vspace*{-8mm}
\end{center}
\end{table}

The evaluation of the theoretical uncertainties was the subject of an intense debate in the years preceding the discovery~\cite{BaglioDjouadiTevatron,Baglio:2010ae,Baglio:2011wn}. Three sources of uncertainty had to be considered for gluon fusion: the scale variation, which estimates the missing higher orders; the use of the effective theory with an infinitely heavy top quark at NNLO, which affects in particular the $b$--quark loop and the electroweak corrections; and the uncertainties from the PDFs and $\alpha_s$, which were significant and differed between the various PDF sets~\cite{Djouadi:2003jg}. It was argued that the latter, which reflect to a large extent the theoretical assumptions made in the fits, should not be combined in quadrature with the other theoretical errors, leading to larger total uncertainties than those adopted by the experiments at the time~\cite{Baglio:2012et}. 

Let us describe in more detail how these uncertainties are evaluated, following Refs.~\cite{BaglioDjouadiTevatron,Baglio:2010ae} and the reports of the LHCHWG~\cite{YR1,YR2,YR3,YR4}.

The scale uncertainty is meant to estimate the effect of the unknown higher--order corrections. It is obtained by varying the renormalization and factorization scales $\mu_R$ and $\mu_F$ around a central value $\mu_0$, usually chosen to be of the order of the hard scale of the process ($\mu_0=\mH$ or, since a LHCHWG recommendation, $\mu_0=\frac12\mH$ for gluon fusion), in the range $\mu_0/\kappa\leq\mu_R,\mu_F\leq\kappa\mu_0$ with $\kappa=2$, often with the additional constraint $\frac12\leq\mu_R/\mu_F\leq2$. This procedure is a convention, and there is no guarantee that it covers the true size of the missing corrections, in particular when the perturbative series converges slowly; for gluon fusion, where the NLO and NNLO corrections are larger than the LO scale variation would suggest, a wider range of variation was advocated in Ref.~\cite{BaglioDjouadiTevatron}. The N$^3$LO calculation~\cite{ggHN3LO,ggHN3LO_2} has a posteriori shown that the NNLO scale variation was a reasonable estimate.
 
The PDF uncertainties reflect the uncertainties of the experimental data and of the theoretical assumptions used in the global fits of the parton distribution functions. Each PDF set provides a prescription to estimate them, through Hessian eigenvector sets or Monte Carlo replicas, usually at the 68\% confidence level. Before the discovery, the various sets, in particular those of the CTEQ, MSTW and NNPDF groups on the one hand and of the ABM and HERAPDF groups on the other~\cite{Nadolsky:2008zw,Martin:2009iq,Lai:2010vv,Martin:2009bu,Ball:2010de,Ball:2011mu,Alekhin:2009ni,H1:2009pze,Gluck:2007ck}, gave gluon--fusion cross sections that differed by more than their quoted uncertainties, a consequence of different data sets, treatments of the heavy quarks and values of $\alpha_s$. The PDF4LHC prescription adopted by the LHCHWG~\cite{Alekhin:2011sk,Botje:2011sn} was to take the envelope of the predictions of the CTEQ, MSTW and NNPDF sets; it was later replaced by the combined PDF4LHC15 and PDF4LHC21 sets~\cite{PDF4LHC15,PDF4LHC21}, in which these sets are statistically combined. The {\it $\alpha_s$ uncertainty} is correlated with the PDF one, since the PDFs are fitted together with $\alpha_s$, and the two are usually evaluated together, varying $\alpha_s(M_Z)$ within its uncertainty with the corresponding PDF sets. Since the gluon--fusion cross section is proportional to $\alpha_s^2$ at LO and receives large corrections, it is particularly sensitive to the value of $\alpha_s$ and its associated error.

There are, in addition, uncertainties that are specific to each process. For gluon fusion, the NNLO and higher corrections were calculated in the effective theory with an infinitely heavy top quark, while the bottom quark loop and the mixed QCD--electroweak corrections are known only at lower orders; Ref.~\cite{BaglioDjouadiTevatron} assigned to these approximations a separate uncertainty, which has since been considerably reduced by the exact calculation of the top--mass effects at NNLO~\cite{ggHmtNNLO}. For the processes that are known at N$^3$LO, the missing N$^3$LO PDFs are now one of the dominant sources of uncertainty.

How these uncertainties should be combined was the subject of the debate mentioned above. The scale uncertainty has no statistical meaning, and is best viewed as a range of equally plausible values; the PDF and $\alpha_s$ uncertainties, on the other hand, are intended as Gaussian--like errors. The LHCHWG initially chose to add the scale and PDF+$\alpha_s$ uncertainties linearly. In Refs.~\cite{BaglioDjouadiTevatron,Baglio:2010ae}, it was argued that the PDF+$\alpha_s$ uncertainty should be applied to the cross sections obtained at the extreme values of the scale range, so that the uncertainties are effectively added linearly, the additional uncertainty from the effective theory being added on top; this led to total uncertainties significantly larger than those used in the Tevatron analyses of the time, which combined the uncertainties in quadrature.

 Uncertainties  affect also the Higgs decay branching ratios~\cite{BRuncert,YR1}. In the main decay mode of a light Higgs, $H\to b\bar b$, the largest uncertainties are the parametric ones from $\alpha_s$ and the bottom quark mass $m_b$, while the scale uncertainty is rather small as the width is calculated at sufficiently high order. Additional sources are also present in other decays: $\alpha_s$ and the charm quark mass $m_c$ in $H\to c\bar c$ and the scale variation in $H\to gg$ as a result of its large QCD corrections. The uncertainties in the partial widths into leptons and massive gauge bosons, as well as in the $\gamma\gamma$ and $Z\gamma$ decays, are very small. However, they are sizable in the decay branching ratios as the errors in the main $H\to b\bar b$ decay mode of a light Higgs propagate through the total width to all the other decays. But in the case of BR$(H\to b\bar b)$, there is a partial cancelation which makes that the uncertainty is in fact smaller. 
 
\begin{figure}[!h]
\begin{center}
\includegraphics[width=0.7\textwidth]{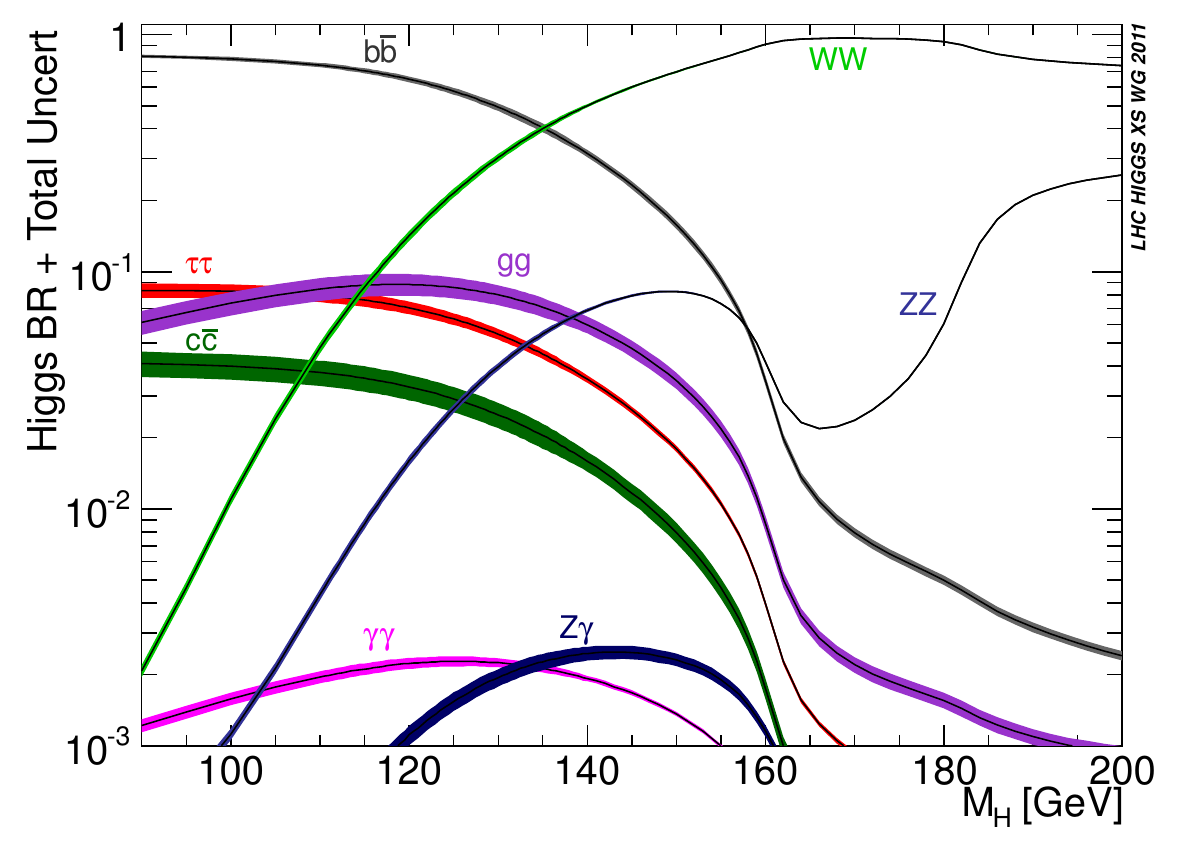}
\vspace*{-3mm}
\caption{The branching ratios of the SM Higgs boson, including their uncertainties (left),  as a function of its mass \cite{BRuncert}.}
\label{fig:BRwidth}
\end{center}
\vspace*{-7mm}
\end{figure}

 The Higgs decay branching ratios, as recommended by the LHCHWG \cite{YR1} are displayed in Fig.~\ref{fig:BRwidth} as a function of $M_H$ in the mass range 100--200 GeV; the associated uncertainties are shown as bands.  The latter consist of the parametric uncertainties, from $\alpha_s$ and the bottom, charm and top quark masses, and of the theoretical uncertainties from the missing higher orders in each partial width; in Ref.~\cite{BRuncert}, the former were added in quadrature and the latter linearly.
 The uncertainties on $\bar m_b$, $\bar m_c$ and $\alpha_s$ translate into an uncertainty of about 2--5\% on the $WW^*$, $ZZ^*$ and $\gamma\gamma, \gamma Z$ branching ratios, while for $b\bar b$ the partial cancellation reduces it~\cite{BRuncert,Baglio:2010ae}.  For $\mH=125.09$ GeV, the SM predicts $\Gamma_H=4.09$ MeV~\cite{YR4}, with an uncertainty of a few percent, dominated by the parametric uncertainties on the bottom quark mass and on $\alpha_s$ as discussed above.

Finally, in all search channels, the uncertainties on the production cross section and on the decay branching ratio have to be combined. It was shown in Ref.~\cite{Baglio:2010ae} that, for channels like $gg\!\to \! H\!\to \! WW^*$ or $\gamma\gamma$, the branching ratio uncertainties, which had often been ignored, are non--negligible, and that the total uncertainty on the rate $\sigma\times{\rm BR}$ is larger than the one on the cross section alone. Since then, the theoretical and parametric uncertainties have been considerably reduced: the total uncertainty on the gluon fusion cross section is now 6--10\%, depending on whether the theoretical and PDF+$\alpha_s$ uncertainties are added in quadrature or linearly, and those on the main branching ratios 1--2\%~\cite{LHCHWG136,YR4,HdecayUpdate}.

Note that for the main production channel, $gg \to H$,  total theoretical uncertainty on the inclusive cross section, which was of order 15\% at the time of the discovery, has been reduced to $^{+4.6}_{-6.7}\%$ from the missing higher orders and the remaining approximations, and $\pm3.2\%$ from the PDFs and $\alpha_s$, at $\sqrt s=13.6$ TeV~\cite{LHCHWG136}. However, for the exclusive channels with jet vetoes, such as $gg\to H\to WW^*\to\ell\nu\ell\nu$ in the zero--jet bin, the uncertainties are larger. In fact, the uncertainties are always larger in the non-inclusive rates and in the distributions to which we turn now.\vspace*{-2mm} 

\subsubsection[Differential distributions and Monte Carlo tools]{Differential distributions and Monte Carlo tools\protect\footnote{A  large part of this discussion was held in Ref.~\cite{DjouadiGrazzini} which, unfortunately, did not appear on arXiv.}}

Experiments have a finite acceptance, and the analyses impose cuts on the final states to isolate the signal from the background. Therefore, the inclusive cross sections of the previous discussion are not sufficient and differential distributions are needed. The (multi)-differential distributions  are subject to higher--order corrections that are typically much more complicated to evaluate that the ones affecting the fully inclusive quantities. Nevertheless, for the main Higgs production channels discussed before, the gluon-fusion mechanism, various tools allow one to obtain predictions that account for the experimental cuts, or to compute specific distributions. In fact, even before the Higgs discovery, the fully differential NNLO cross section is available in two parton-level Monte Carlo (MC) simulation codes, {\sc
FehiPro}~\cite{Anastasiou:2005qj,Anastasiou:2009kn} and {\sc
HNNLO}~\cite{Catani:2007vq,Grazzini:2008tf}.

The Higgs transverse-momentum spectrum $p_T$ has been evaluated at NLO 
\cite{deFlorian:1999zd,Ravindran:2002dc,Glosser:2002gm}, together with the NNLL resummation of the logarithmically enhanced contributions at small $p_T$ \cite{Bozzi:2005wk,deFlorian:2011xf}. In the {\sc HRes}  program \cite{deFlorian:2012mx}, this calculation was extended to include Higgs decays into  $\gamma\gamma, WW\to 2\ell2\nu$ and $ZZ\to 4\ell $ with the quark mass effects included up to NLL+NLO \cite{Grazzini:2013mca}. All these results have been used by experimentalists. In particular, the NNLL+NNLO calculation of
the Higgs spectrum \cite{deFlorian:2011xf,deFlorian:2012mx} has been used to tune \cite{Davatz:2004zg} the $p_T$ spectrum from MC event
generators, as a way to take into account higher-order perturbative effects. In Ref.~ \cite{Boughezal:2013uia,Chen:2014gva}, the calculation of the Higgs plus jet cross section has been completed up to NNLO but in the large--$m_t$ approximation, i.e~\cite{Boughezal:2015dra}. ${\cal O}(\alpha_s^5)$, allowing to improve the  predictions for the Higgs $p_T$ spectrum 

In associated Higgs  production  with $W/Z$ bosons, the fully differential distribution is known at NNLO in the $W\!H$ case \cite{Ferrera:2011bk} and it was later extended to the $Z\! H$ case \cite{Ferrera:2014lca,Campbell:2016jau,Caola:2017xuq,Gauld:2019yng,Behring:2020uzq}. Complete differential calculations of the $W\!H$ process including production and decay have also been performed but at NLO \cite{Banfi:2012jh}. These allow one to assess the impact of radiative effect when severe selection cuts are applied, as is the case in  boosted object analyses \cite{Butterworth:2008iy}. A study of Ref.~\cite{Ferrera:2013yga} shows, e.g., that QCD radiative corrections are  satisfactorily accounted for by MC event generators. In vector boson fusion, fully differential NLO QCD plus electroweak  calculations are available since some time in the programs {\sc VBF@NLO} \cite{Figy:2003nv} and {\sc HAWK} \cite{CiccoliniDennerDittmaier,CiccoliniDennerDittmaier_2,Han:1992hr}. In the case of the  $pp \to t \bar t H$ process, the differential NLO predictions are also available but do not account for top quark decays \cite{BeenakkerttH,BeenakkerttH_2,ReinaDawsonttH_2,Dawson:2003zu}; results concerning this case have been obtained shortly after Higgs discovery, using a method introduced in  Ref.~\cite{Artoisenet:2012st}.

An important issue is the evaluation of the theoretical uncertainties in the differential cross sections. The background to Higgs production in the dominant gluon fusion channel, particularly in the $H \to W^+W^-$ topology, depends on the number of observed jets that accompany the Higgs and  the experimental output thus depend on the number of jets reconstructed in the event, namely 0, 1 or 2 and more jets. The splitting induces large
logarithms of the ratio $M_H/p_T^{\rm jet}$. The straightforward way  to evaluate the theoretical uncertainty in the zero-jet bin, by performing scale variation, leads to a small uncertainty in general, indicating a possible cancellation between logarithms of the $p_T$ cut and the large corrections to the Higgs cross section, signaling a possible underestimation of the uncertainty. 

A prescription for estimating the perturbative uncertainty in this case was proposed in
Ref.~\cite{Stewart:2011cf}:  start with the inclusive cross section for the production of $N$ or more jets,  $\sigma_{\geq N}$, and define the exclusive $N$-jet cross sections using $\sigma_N = \sigma_{\geq N} - \sigma_{\geq N+1}$. Assuming that the errors in the different $\sigma_{\geq N}$ are uncorrelated, the uncertainties and correlations in $\sigma_N$ follow from standard error propagation. This prescription leads to a more conservative estimate of the uncertainty in the zero-jet bin, but in some cases may overestimate the theoretical error. 

Since then, the predictions for the differential distributions have made enormous progress. For gluon fusion, the fully differential cross section is now known at N$^3$LO in QCD~\cite{ChenN3LOdiff}, and the transverse momentum and rapidity distributions have been resummed to N$^3$LL$'$ accuracy and matched to the fixed--order results~\cite{BillisN3LL}; the Higgs boson production in association with a jet is known at NNLO~\cite{Boughezal:2013uia,Chen:2014gva,Boughezal:2015aha}, and its transverse momentum spectrum at large $p_T$, where the effective theory breaks down, has been computed at NLO with the full top quark mass dependence~\cite{JonesKernerLuisoni,ggHN3LO,Anastasiou:2016cez,ggHN3LO_2,Greiner:2016awe,Chen:2021azt}. For vector boson fusion, the fully differential NNLO corrections were computed in the projection--to--Born approach~\cite{Cacciari:2015jma}; for $VH$ and $t\bar tH$ production, fully differential NNLO results are available~\cite{Ferrera:2014lca,ttHNNLO,BeenakkerttH,BeenakkerttH_2,ReinaDawsonttH,Dawson:2003zu}. The jet--veto logarithms have been resummed at NNLL accuracy and matched to the NNLO predictions~\cite{Banfi:2012jm,Becher:2013xia,Stewart:2013faa}, which put the treatment of the jet--binned uncertainties on a much firmer basis.

Let us now turn to the Monte Carlo event generators that are indispensable tools for the analysis and interpretation of experimental data. Via a simulation of all stages of the hadronic collision, from the initial state radiation to the hard scattering process including underlying events,  to the final state radiation, the
hadronization and the detector resolution effects, they provide a realistic description
of the collisions. Historically, MC generators were based on a set of Born
level underlying processes on which initial and final state QCD radiation is built,  using  parton showers (PS), i.e.  a cascade of subsequent multiparton emissions is generated using soft and collinear approximations \cite{Buckley:2011ms}. These generators were essentially at LO and could hardly describe an event with one or more hard jets.

During the first LHC runs, MC event generators benefited from various theoretical developments which significantly improved their predictions and event simulations. An achievement is the possibility of including consistently the exact NLO corrections in the simulation, so as to achieve a NLO+PS generator. This matching,  pioneered in Ref.~\cite{Frixione:2002ik}, allows one to combine the flexibility of the MC parton shower with the NLO accuracy of a fixed order calculation. For $gg\to H$, the description of the recoiling jet is e.g. exact when using the corresponding tree-level $H\!+\!\,1$jet matrix element and the virtual correction is included to have full NLO accuracy. NLO+PS matching is now implemented in three generators: {\sc MC@NLO} \cite{Frederix:2011zi}), {\sc POWHEG-BOX} \cite{Frixione:2007vw} and {\sc SHERPA} \cite{Gleisberg:2008ta}. Thanks to the progress in automatizing NLO calculations~\cite{Ossola:2007ax,Hirschi:2011pa}, the main Higgs production cross sections \cite{Hamilton:2009za,Alioli:2008tz,Frederix:2011zi,Nason:2009ai,D'Errico:2011um,Garzelli:2011vp,Luisoni:2013cuh,Hartanto:2015uka} and  their most important backgrounds \cite{Hamilton:2010mb,Frederix:2011qg,Melia:2011tj,Cascioli:2013gfa} are now available in the context of NLO+PS. The extension of the matching to NNLO has been performed by various groups \cite{Hamilton:2012rf,Alioli:2013hqa,Hoeche:2014aia} and first NNLO+PS simulations for $gg\to H$ production appeared in Ref.~\cite{Hamilton:2013fea,Hoche:2014dla,Hamilton:2015nsa}. 

 Other studies consider the possibility to merge PS simulations with
high--multiplicity tree--level matrix elements, see e.g.\ Refs.~\cite{Frederix:2012ps,Hamilton:2012np}. Since then, NNLO+PS simulations have become available for all the main processes. Besides the NNLOPS~\cite{Hamilton:2013fea}, UNNLOPS~\cite{Hoeche:2014aia} and GENEVA~\cite{Alioli:2013hqa} approaches, the MiNNLO$_{\rm PS}$ method~\cite{MiNNLO,Astill:2016hpa,Alioli:2019qzz,Zanoli:2021iyp} allows NNLO accuracy to be reached directly in the POWHEG framework without a posteriori reweighting, and has been applied to some important processes. The multi--jet merging at NLO, for instance in the FxFx and MEPS@NLO schemes~\cite{Frederix:2012ps}, is used to describe Higgs production with several jets, and the electroweak corrections are increasingly included in the event generators. The general--purpose event generators PYTHIA~8~\cite{Pythia83}, HERWIG~7~\cite{Herwig7} and SHERPA~\cite{Sherpa22}, combined with the NLO and NNLO matching programs mentioned above, are the standard tools of the experimental analyses.

More recently, NNLO+PS simulations have been extended to $t\bar t$ production~\cite{Mazzitelli:2020jio}, and parton showers with controlled logarithmic accuracy were developed~\cite{Dasgupta:2020fwr}.

Besides the fiducial and differential cross sections, measured mainly in the $\gamma\gamma$ and $4\ell$ channels~\cite{ATLASdiff2023,CMSdiff2026}, the experiments use since Run~II the simplified template cross sections (STXS)~\cite{YR4,BergerSTXS}: the cross section of each production mode is measured in exclusive bins of $p_T^H$, number of jets, $m_{jj}$ or $p_T^V$, defined at the particle level and chosen to limit the theory dependence while keeping the sensitivity to new physics. The combined measurements~\cite{ATLASNature,CMScomb2026} are the main input to the interpretations of \S\ref{sec:1.4.1}.

\clearpage
\subsubsection{The Higgs search channels}\vspace*{-2mm}

Producing the Higgs boson at the LHC is relatively easy thanks to the high energy and luminosity of the machine, but detecting it in the hadronic environment is another story. The cross sections for the production of jets are ten orders of magnitude larger than the Higgs cross section, and even those for the production of single $W$ and $Z$ bosons are three to four orders of magnitude larger. The search strategies exploit the specific kinematical features of the signal, and focus on the decay modes of the Higgs boson, and of the particles produced in association with it, that are the easiest to separate from the backgrounds; the purely hadronic decays $H\to b\bar b$, $c\bar c$ and $gg$ in gluon fusion were considered as  hopeless. The channels that have been used are the following~\cite{DjouadiGrazzini,Djouadi2014,DMreview,ATLASPhysRep}.

$\bullet$ $H\to\gamma\gamma$~\cite{Gunion:1986cc,Gunion:1987ke,Rainwater:1997dg}: the Higgs boson is mainly produced in gluon fusion, with smaller contributions from VBF, $VH$ and $t\bar tH$~\cite{ATLASdisc,CMSdisc}. The signal appears as a narrow peak in the diphoton invariant mass, with a resolution of one to two percent, on top of a smoothly falling background that is determined from the sidebands. The irreducible background is the QCD production of photon pairs, through $q\bar q\to\gamma\gamma$ and the loop--induced $gg\to\gamma\gamma$ process; the reducible background comes from $\gamma+$jet and dijet events in which jets, in particular those containing energetic $\pi^0$ mesons, are misidentified as photons. The analyses classify the events into categories with different signal--to--background ratios and mass resolutions, and use the additional jets, leptons or missing energy to tag the VBF, $VH$ and $t\bar tH$ production.

$\bullet$ $H\to ZZ^*\to4\ell$~\cite{Gunion:1987ke,Barger:1990mn} with $\ell=e,\mu$: this ``golden'' channel provides a fully reconstructed final state with a mass resolution of one to two percent and a signal--to--background ratio larger than one. The irreducible background is the continuum production of $ZZ^*$ and $Z\gamma^*$ pairs through $q\bar q$ annihilation and the loop--induced $gg\to ZZ$ process, and the reducible backgrounds are $Z+$jets and $t\bar t$ production with non--prompt or misidentified leptons. The angular distributions of the four leptons provide, in addition, information on the spin and parity of the Higgs boson.

$\bullet$ $H\to WW^*\to\ell\nu\ell\nu$~\cite{Barger:1990mn,Glover:1988fe,Rainwater:1999sd,Kauer:2000hi}: this channel has a large rate but no mass peak, because of the two neutrinos. The main background is the continuum production of $W$ pairs, which can be reduced using the spin correlations in the Higgs decay that favor small opening angles between the charged leptons~\cite{DittmarDreiner}; the other backgrounds are $t\bar t$ and single top production, which are suppressed by vetoing jets and classifying the events into bins of zero, one and two or more jets, $W+$jets with a misidentified lepton, Drell--Yan production, and $WZ$, $ZZ$ and $W\gamma^{(*)}$ production. The signal is extracted from the distribution of the transverse mass of the dilepton and missing energy system.

$\bullet$ $H\to\tau^+\tau^-$~\cite{Ellis:1987xu,Rainwater:1998kj,Plehn:1999xi}: the Higgs boson is selected in association with one jet, in which case it is produced with a large transverse momentum in gluon fusion, or two jets in the VBF topology. The final states with both $\tau$ leptons decaying leptonically, one leptonically and one hadronically, or both hadronically, are considered, and the $\tau\tau$ invariant mass is reconstructed approximately. The dominant and irreducible background is $Z\to\tau\tau$, which is estimated from $Z\to\mu\mu$ events in which the muons are replaced by simulated $\tau$ leptons, followed by $W+$jets and multijet events with misidentified $\tau$ leptons and $t\bar t$ production.

$\bullet$ $VH\to Vb\bar b$~\cite{Stange:1993ya,Stange:1994bb}: the Higgs boson is produced in association with a $W$ or $Z$ boson decaying into leptons or neutrinos, which provide the trigger and a strong background rejection. The main backgrounds are the production of $W$ and $Z$ bosons with heavy--flavor jets, $t\bar t$ and single top production, and multijet events; the diboson process $VZ$ with $Z\to b\bar b$ has the same topology and is used to validate the analysis. Requiring a large transverse momentum of the vector boson and of the Higgs boson, and using jet substructure techniques~\cite{Butterworth:2008iy}, significantly improves the sensitivity.

$\bullet$  $t\bar tH$~\cite{Marciano:1991qq,Gunion:1990kf,Dai:1993cp,Maltoni:2002jr}: the associated production with top quarks is searched for with the Higgs boson decaying into $b\bar b$, $\gamma\gamma$, $WW^*$, $\tau\tau$ or $ZZ^*$, leading to final states with many $b$ jets, photons or multiple leptons. The main backgrounds are $t\bar t+$jets, in particular $t\bar t b\bar b$ which is difficult to model, and $t\bar tW$ and $t\bar tZ$ production in the multilepton channels.

$\bullet$ The rare decays $H\to\mu^+\mu^-$~\cite{Plehn:2001qg,Han:2002gp} and $H\to Z\gamma\to\ell\ell\gamma$: they provide narrow peaks in the dimuon and $\ell\ell\gamma$ invariant masses, on top of the very large Drell--Yan $\mu\mu$ background and the $Z\gamma$ and $Z+$jets backgrounds, respectively. Their sensitivity was too low at the time of the discovery and they required the large data samples of Runs~II and III.

The VBF topology plays a special role in several of these channels: the two forward jets with a large rapidity separation and invariant mass, and the absence of hadronic activity between them due to the colorless exchange~\cite{Cahn:1986zv,Barger:1991ib,Bjorken:1992er,Barger:1994zq}, allow one to reduce the backgrounds to a level comparable to the signal. It is also worth recalling that the importance of the various channels was quite different from what was anticipated before the LHC~\cite{Djouadi:2000gu,Cavalli:2002vs,Assamagan:2004mu}: the $VH\to Vb\bar b$ channel, considered hopeless at the LHC until the proposal of the jet--substructure analyses~\cite{Butterworth:2008iy}, eventually led to the observation of the $H\to b\bar b$ decay in 2018, and the $t\bar tH$ process was observed with the Run~II data rather than at the high--luminosity LHC.\vspace*{-3mm}

\subsubsection{The evidence and the discovery}

\begin{figure}[!h]
\vspace*{-3mm}
\centering
\begin{minipage}[c]{0.5\textwidth}\centering\includegraphics[width=\textwidth]{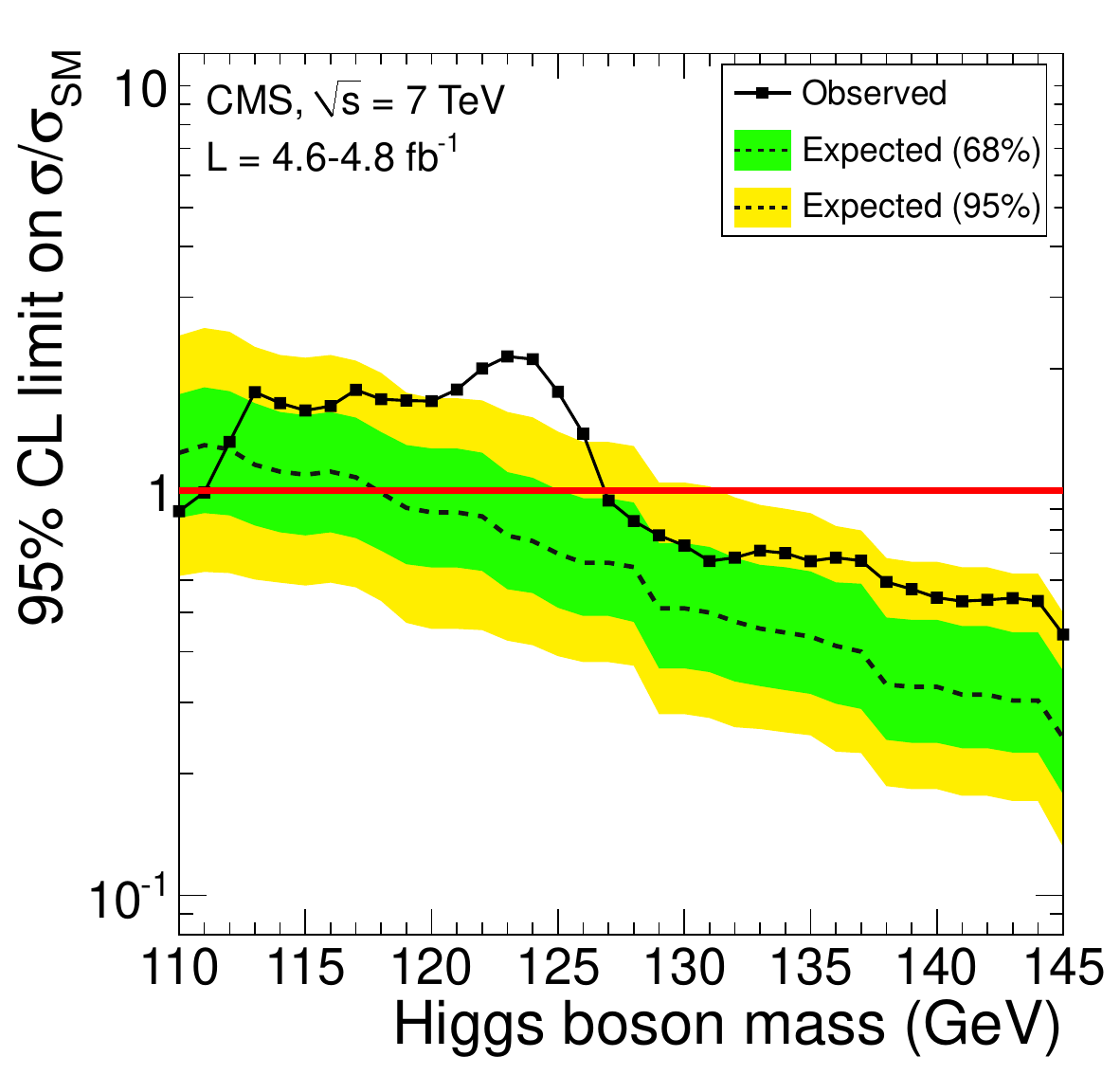}\end{minipage}\hspace*{1mm}
\begin{minipage}[c]{0.5\textwidth}\centering\includegraphics[width=\textwidth]{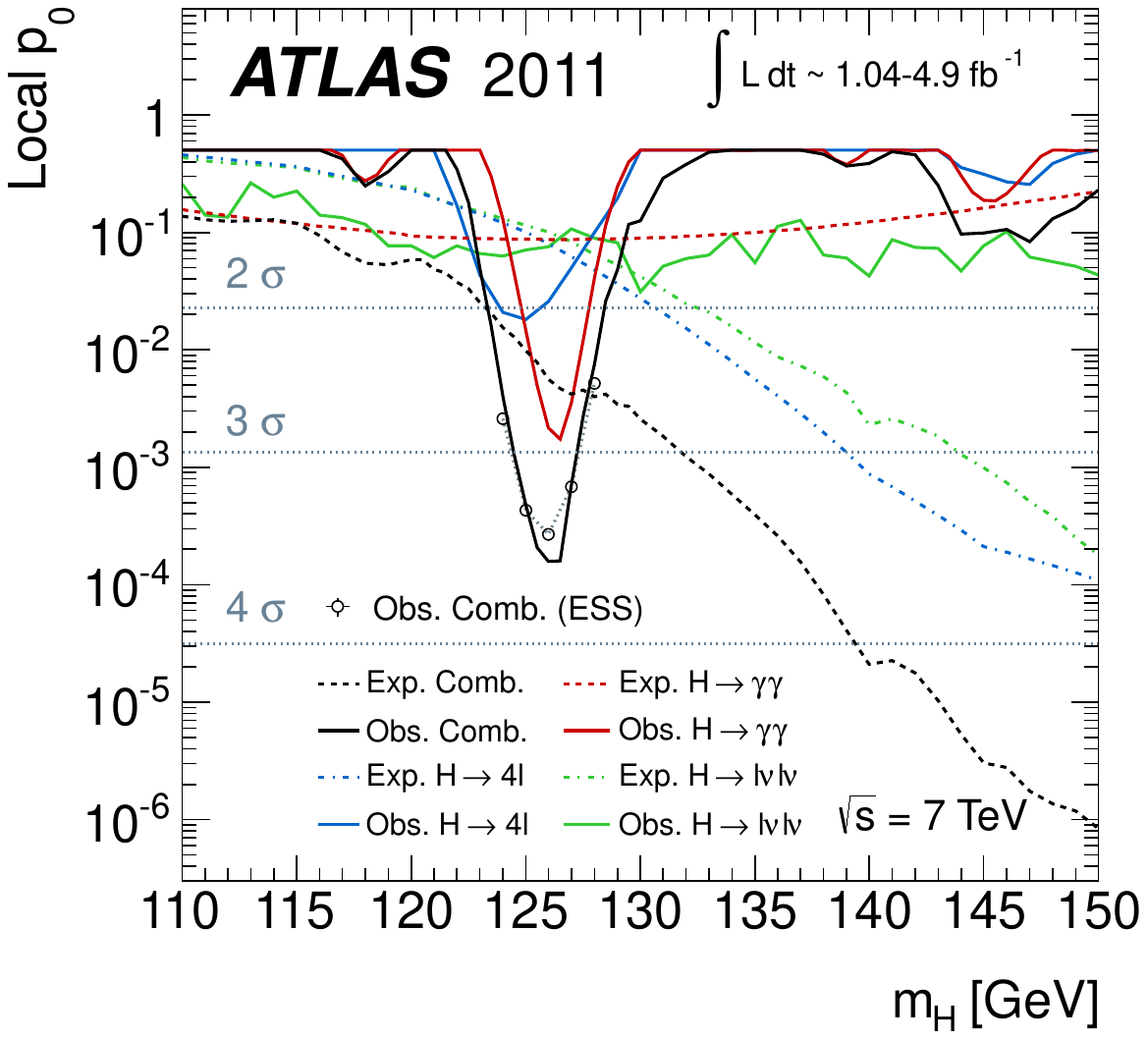}\end{minipage}
\caption{The first $3\sigma$ evidence for a SM--like Higgs boson in the CMS and ATLAS searches with $\sqrt s=7$ TeV and about 5 fb$^{-1}$ of data. Left: the 95\% CL upper limits on the signal strength parameter $\mu = \sigma / \sigma_\text{SM}$
 for the SM Higgs hypothesis as a function of the Higgs mass in the range 110--145 GeV observed by CMS \cite{CMS:2012zhx}. 
 Right: The local probability $p_0$ for a background-only experiment to be more signal-like than in the observation of ATLAS \cite{ATLAS:2012ae}.}
\label{fig:evidence}
\vspace*{-3mm}
\end{figure}

The LHC experiments started their searches in 2010 first at a c.m. energy of 7 TeV and at the end of 2011 they collected 
about 5 fb$^{-1}$ per experiment. At the end of the year, in December 13,  the ATLAS and CMS collaborations held a joint seminar at CERN to report on the status on their searches. They announced that they had excluded a SM Higgs boson in most of the mass range up to about 600 GeV, except for a narrow window between about 115 and 127 GeV, in which they observed an excess of events at an invariant mass of around 125 GeV in the $\gamma\gamma$ and $ZZ^*\to4\ell$ channels. The local significance of the ``excess'' was 3.1$\sigma$ for a Higgs boson mass hypothesis of 124 GeV at CMS while, in the case of ATLAS, it was 3.5$\sigma$ at a mass of 126 GeV; see Fig.~\ref{fig:evidence}~\cite{CMS:2012zhx,ATLAS:2012ae}.  The two collaborations were rather cautious and did not attempt to combine their results, preferring to continue collecting data and refine their analyses. But most theorists viewed this excess as the evidence for the Higgs boson and started to celebrate Christmas before the day\footnote{A large number of theory papers (including two from the authors) appeared the next days to discuss the interpretation and the possible implications of the excess, despite the caution of the experimentalists.}.  

In 2012, the LHC started to operate at an energy of 8 TeV and in  the beginning of summer the two experiments collected about 5 fb$^{-1}$ of data to be added to the 7 TeV data. The long awaited discovery was finally announced on 4 July 2012 in a memorable seminar: ATLAS observed an excess with a local significance of 5.9 standard deviations at a mass of about 126 GeV \cite{ATLASdisc} and CMS an excess with a significance of 5.0 standard deviations at a mass of about 125.3 GeV \cite{CMSdisc}. In both experiments, the $\gamma\gamma$ and $ZZ^*\to4\ell$ channels drove the discovery, with significant contributions from the $WW^*$ channel, while the $\tau\tau$ and $b\bar b$ channels were not yet sensitive. The rates were compatible with the SM expectation within the large uncertainties of the time, and the observation of the $\gamma\gamma$ decay implied that the new particle could not have spin one, by the Landau--Yang theorem.

\begin{figure}[!h]
\vspace*{-3mm}
\centerline{
\begin{minipage}[c]{0.49\textwidth}\centering\includegraphics[width=\textwidth]{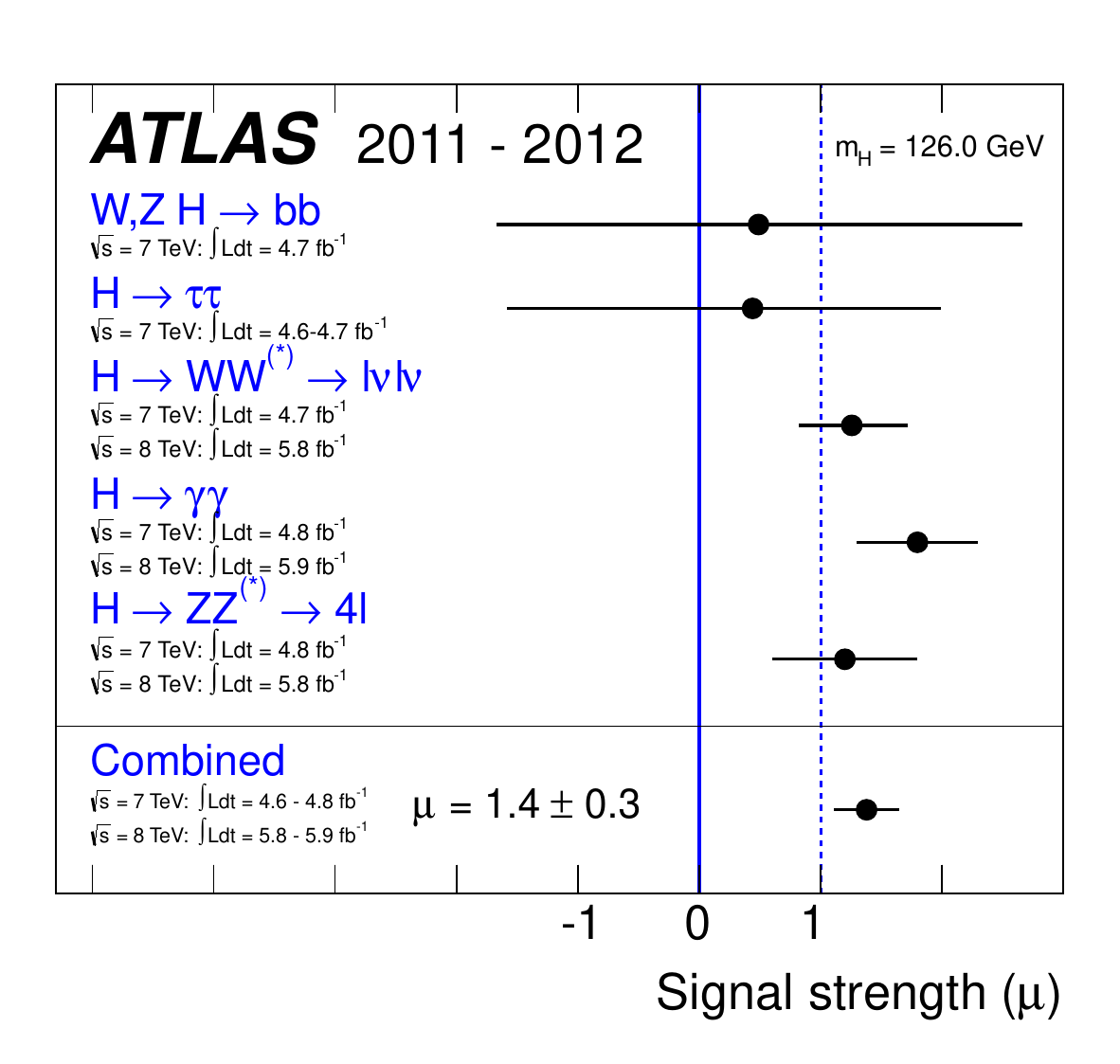}\end{minipage}\hspace*{-1mm}
\begin{minipage}[c]{0.55\textwidth}\centering\includegraphics[width=\textwidth]{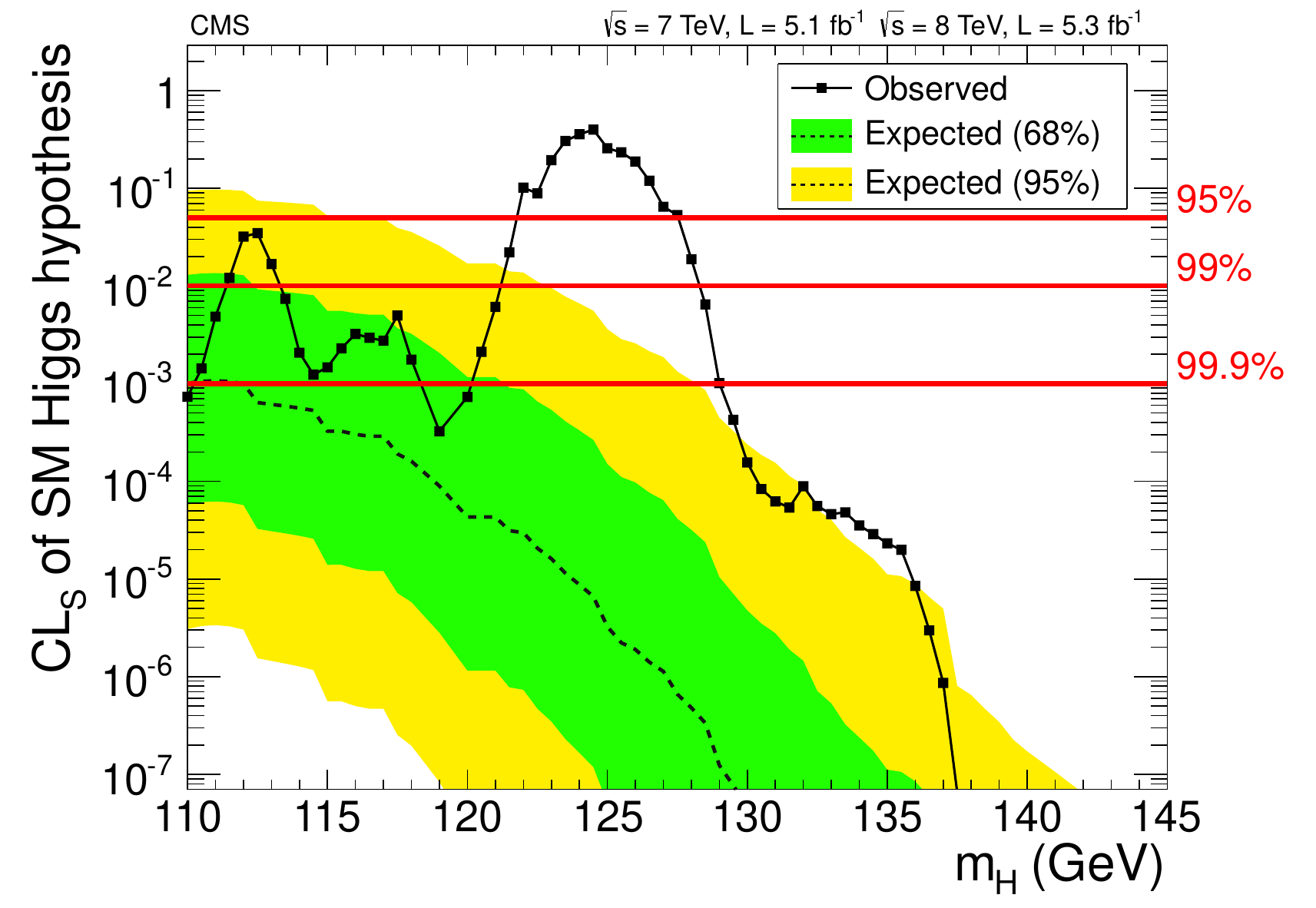}\end{minipage}
}
\vspace*{-3mm}
\caption{Left: measurements of the signal strength parameter $\mu$ for $\mH=126$ GeV for the individual channels and their combination in the analysis of the ATLAS discovery paper~\cite{ATLASdisc}. Right: the CL$_s$ values for the SM Higgs boson hypothesis as a function of $\mH$ in the range 110--145 GeV in the CMS discovery paper; the background--only expectations are represented by their median (dashed line) and by the 68\% and 95\% CL bands~\cite{CMSdisc}.}
\label{fig:discovery}
\vspace*{-3mm}
\end{figure}

The results of the two experiments at the time of the discovery are summarized in Fig.~\ref{fig:discovery}~\cite{ATLASdisc,CMSdisc}. The left panel shows the signal strength $\mu$, the ratio of the measured rate to the SM expectation, obtained by ATLAS for $\mH=126$ GeV in the individual channels and in their combination. The excesses in the $\gamma\gamma$ and $ZZ^*\to4\ell$ channels, and to a lesser extent in the $WW^*$ channel, drive the result, while the $b\bar b$ and $\tau\tau$ channels were not yet sensitive; the combination, $\mu=1.4\pm0.3$, is compatible with the SM value $\mu=1$. 

The right panel shows the CL$_s$ value of the SM Higgs boson hypothesis obtained by CMS as a function of the Higgs mass: a SM Higgs boson is excluded at 95\% CL wherever the observed curve falls below the corresponding line, which is the case over the whole range except around $\mH\approx125$ GeV, where a SM Higgs boson was expected to be excluded in the absence of a signal (the background--only expectation lies far below) but is not, because the signal is there. 

In terms of significance, ATLAS observed $4.5\sigma$ in the $\gamma\gamma$ channel, $3.6\sigma$ in the $ZZ^*\to4\ell$ channel and $2.8\sigma$ in the $WW^*$ channel, and CMS $4.1\sigma$ in the $\gamma\gamma$ channel and $3.2\sigma$ in the $ZZ^*\to4\ell$ channel~\cite{ATLASdisc,CMSdisc}.

The first step of the probing of the mechanisms of electroweak symmetry breaking and elementary particle mass generation, namely finding a particle that bears the imprint of this mechanism,  was successfully completed.  A second chapter, much longer and more involved, opened up: the detailed study of the properties of the particle.  This chapter, which established with a relatively high accuracy that the new particle is precisely the one predicted by the SM, will be described  in a forthcoming section. Before that, let us discuss the first and immediate implications of the Higgs discovery.


\subsection{Immediate implications of the Higgs discovery}
\label{sec:1.3}

\subsubsection{The Higgs mass and the electroweak precision data}
\label{sec:EWfit}


Before the advent of the LHC, the electroweak precision data collected at LEP, SLC, the Tevatron and elsewhere provided a decisive test of the SM~\cite{LEPEWWG,LEPEWWG_2,Erler:2019hds}. These tests, performed at the per--mille level, probed the quantum corrections of the ${\rm SU(2)_L\times U(1)_Y}$ theory and established its gauge sector with great confidence. An important consequence was that the only missing parameter of the model, the Higgs mass, was constrained indirectly. The Higgs contributes to the electroweak observables through its loop corrections to the $W$ and $Z$ boson self--energies and these can be approximated by the contributions  to the $\rho$ parameter. One has approximately at one loop (the exact expressions can be found in \S I.1.2.2) ~\cite{Veltman:1977kh,Chanowitz:1978uj,Veltman77}: 
\begin{equation}
\Delta\rho = \frac{3\,G_\mu m_t^2}{8\sqrt2\,\pi^2} \bigg( 1- 2.86\, \frac{\alpha_s}{\pi} + \cdots \bigg) - \frac{3\,G_\mu M_W^2}{8\sqrt2\,\pi^2}\,\tan^2\theta_W\,\log\frac{\mH^2}{M_W^2}+\cdots.
\label{eq:drho}
\end{equation}
The term $-2.86\,\alpha_s/\pi$ is the two--loop QCD correction to the top quark contribution; it and the higher--order QCD and electroweak corrections, which are needed to match the precision of the data, have been computed in Refs.~\cite{rhoHO,rhoHO_2,rhoHO_3,rhoHO_4,rhoHO_5,rhoHO_6,rhoHO_7,rhoHO_8,rhoHO_9,rhoHO_10,rhoHO_11,rhoHO_12,Awramik}. While the top quark contribution is quadratic in its mass, the Higgs contribution is only logarithmic, a consequence of the custodial symmetry of the scalar sector known as Veltman's screening theorem~\cite{Veltman77}. The Higgs mass could therefore be constrained only with a modest accuracy, and only once the top quark mass had been measured at the Tevatron.

Taking into account all the precision data in a global fit, the LEP Electroweak Working Group obtained, just before the discovery, a central value~\cite{LEPEWWG,LEPEWWG_2,Djouadi2014}
\begin{equation}
\mH=92^{+34}_{-26}\ {\rm GeV}, \qquad \mH\lsim161\ {\rm GeV}\ \ {\rm at\ 95\%\ CL},
\label{eq:MHfitLEP}
\end{equation}
that had been remarkably stable for two decades, since the top quark was discovered with a mass close to the one predicted by the same precision data. The Gfitter group obtained similar results: $\mH\!=\!91^{+30}_{-23}\;$GeV in 2011 without using direct searches~\cite{Gfitter2011}, and $\mH\!=\!94^{+25}_{-22}\;$GeV in the first analysis after the discovery, using $m_t \!=\!173.2\pm 1\;$GeV~\cite{Gfitter2012}.

With the full Run~I data, about 25 fb$^{-1}$ per experiment at 7 and 8 TeV, the mass of the Higgs boson was measured in the $\gamma\gamma$ and $4\ell$ channels, and the combination of the ATLAS and CMS results gave $\mH=125.09\pm0.24$ GeV~\cite{Aad:2015zhl} (the Run~II measurements have since reduced the uncertainty to about one per mille, $\mH=125.13\pm0.11$ GeV~\cite{PDG2026}). 

\begin{figure}[!h]
\begin{center}
\vspace*{-6mm}
\begin{minipage}[c]{0.47\textwidth}\centering\includegraphics[width=\textwidth]{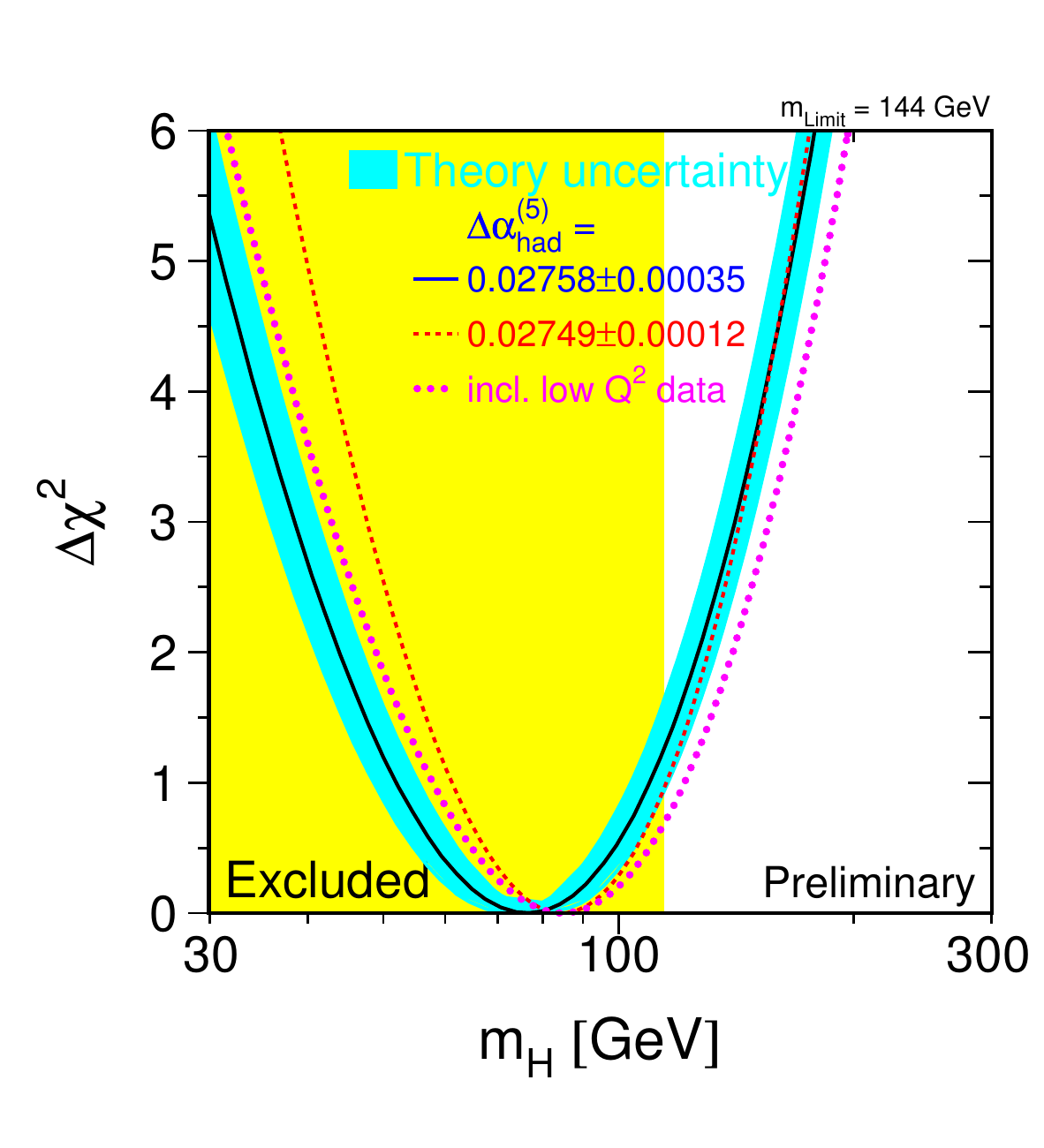}\end{minipage}\hspace*{1mm}
\begin{minipage}[c]{0.45\textwidth}\centering\includegraphics[width=\textwidth]{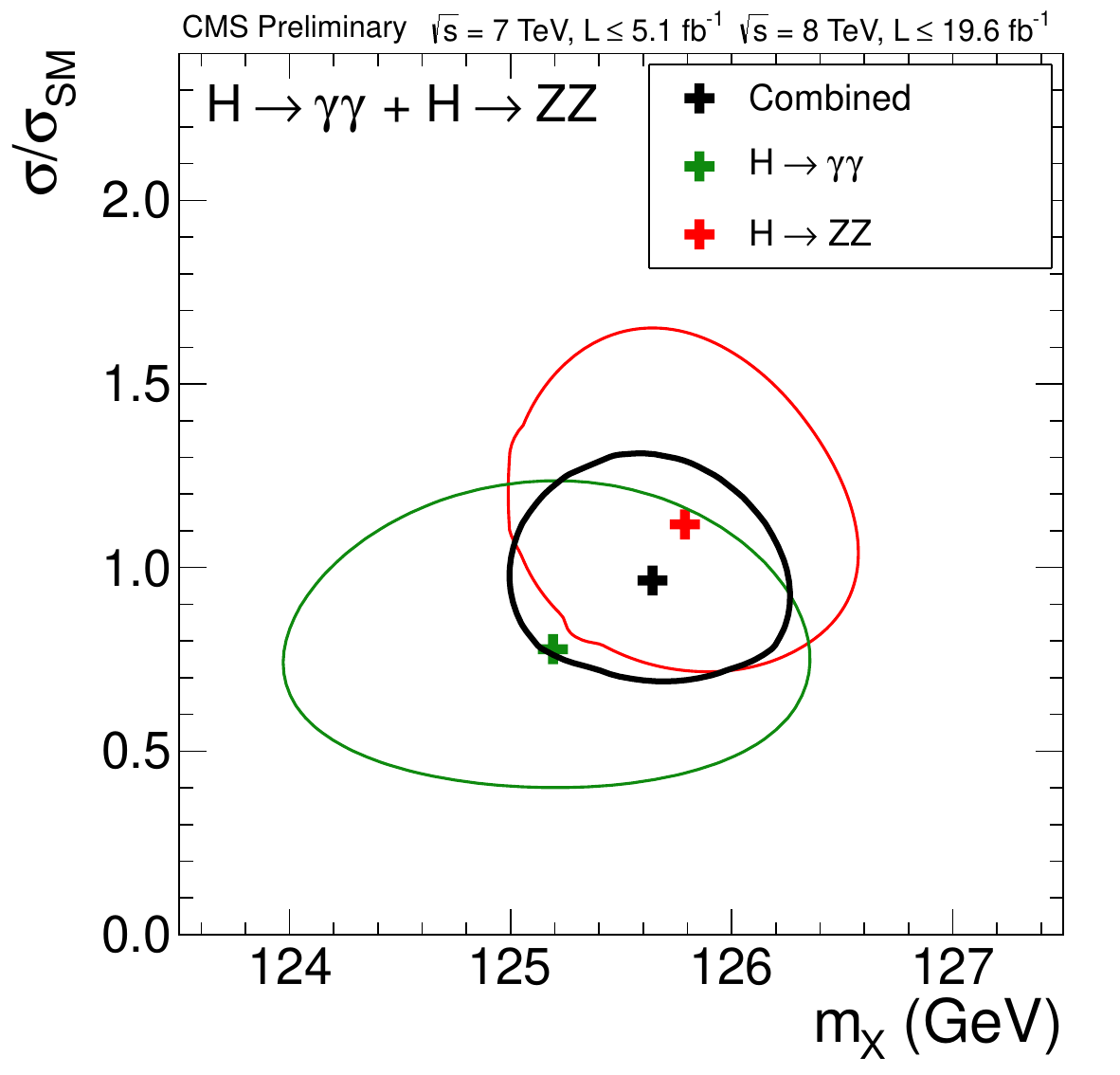}\end{minipage}
\vspace*{-5mm}
\caption{Left: the $\Delta\chi^2$ of the global fit to the electroweak precision data as a function of $\mH$ obtained by the LEP Electroweak Working Group before the discovery, with the theoretical uncertainty shown as a band~\cite{LEPEWWG,LEPEWWG_2}. Right: the 68\% CL contours for the signal strength $\sigma/\sigma_{\rm SM}$ versus the boson mass $M_X$ for the $\gamma\gamma$ and $4\ell$ final states, and their combination, in the first relatively precise measurement of the Higgs mass by CMS~\cite{CMSmass2013}.}
\label{fig:blueband}
\end{center}
\vspace*{-5mm}
\end{figure}

\begin{figure}[!h]
\vspace*{-5mm}
\begin{center}
\includegraphics[width=0.6\textwidth]{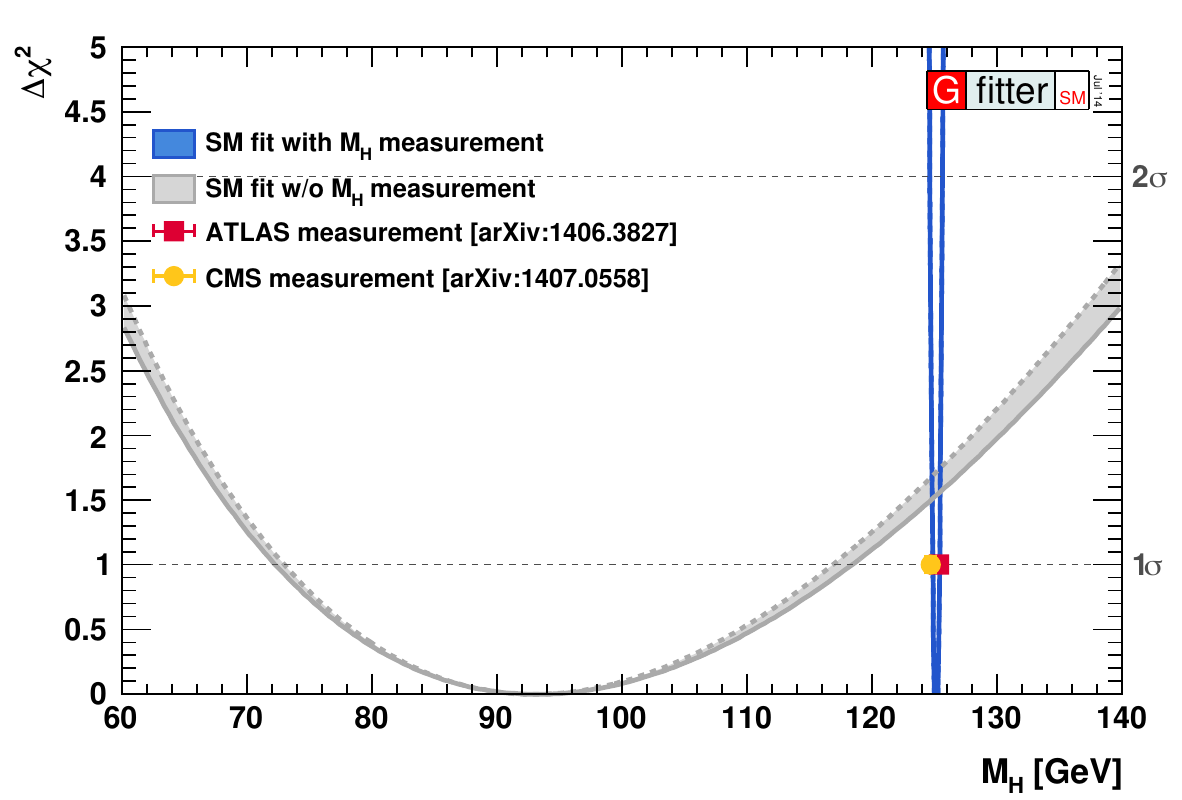}
\vspace*{-2mm}
\caption{The $\Delta\chi^2$ of the Gfitter fit to the electroweak precision data as a function of $\mH$, with and without the theoretical errors, together with the result including the measured Higgs mass~\cite{Gfitter2012,Gfitter2014}; from Ref.~\cite{DjouadiGrazzini}.}
\label{fig:gfitter}
\end{center}
\vspace*{-8mm}
\end{figure}

Hence, the measured Higgs mass lies within about $1\sigma$  of the central values of the fits~\cite{LEPEWWG,LEPEWWG_2,Gfitter2014}. The $\Delta\chi^2$ curve of the LEP fit is shown in the left panel of Fig.~\ref{fig:blueband}, next to the first measurement of the Higgs mass by CMS slightly after the discovery, in which the $\gamma\gamma$ and $4\ell$ channels gave consistent values (right); the related Gfitter curves are shown in Fig.~\ref{fig:gfitter}.

 This is a highly non--trivial consistency check of the SM at the quantum level and a triumph for the theory, in much the same way as, and even more than, the discovery of the top quark with a mass close to the one predicted by the precision data twenty years earlier.

Let us add a few words on the mass measurement itself. The $\gamma\gamma$ and $4\ell$ channels are the only two in which the Higgs decay products are fully reconstructed with a good resolution, 1--2 GeV. The $4\ell$ channel has a small background and relies on the lepton momentum scales, calibrated with the large $Z\to ee,\mu\mu$ samples, while the $\gamma\gamma$ channel has a larger signal rate but requires the extrapolation of the calibration from electrons to photons, which is the main source of systematic uncertainty. With the Run~II data, the most precise results are $\mH=125.11\pm0.09\,({\rm stat})\pm0.06\,({\rm syst})$ GeV from the ATLAS combination of the two channels~\cite{ATLASmass2023,ATLASmassgg2023} and $\mH=125.08\pm0.10\,({\rm stat})\pm0.05\,({\rm syst})$ GeV from the CMS $4\ell$ channel alone~\cite{CMSmass4l2025}, the most precise single--channel measurement; CMS had previously obtained $\mH=125.38\pm0.14$ GeV from the Run~I and 2016 data~\cite{CMS:2020xrn}. The measurements are still dominated by the statistical uncertainty and will improve with more data, and the combination of the full Run~II results of the two experiments is awaited~\cite{PDGHiggs2026}. 

At this level of precision, a subtle effect has to be considered: the interference of the $gg\to H\to\gamma\gamma$ signal with the continuum $gg\to\gamma\gamma$ background shifts the diphoton peak toward lower masses, by an amount of order 100 MeV in the first estimates~\cite{Martin:2012xc,deFlorian:2013psa,Dixon:2013haa} and by about 24 MeV in the latest ATLAS analysis~\cite{ATLASmassgg2023}. As the shift grows with the total width, its measurement from the difference of the $\gamma\gamma$ and $4\ell$ masses provides a constraint on $\Gamma_H$~\cite{Dixon:2013haa}, albeit a weak one at the LHC.


The precision of the electroweak data has improved since then, mainly through the measurements of the $W$ boson mass and of the top  mass at the Tevatron and the LHC, and the measurement of the effective weak mixing angle at hadron colliders. The global fit of the PDG, performed without the direct measurement of the Higgs mass, now gives~\cite{PDG2026}
\begin{equation}
\mH^{\rm fit}=111^{+19}_{-17}\ {\rm GeV},
\label{eq:MHfit}
\end{equation}
in agreement with the direct measurement at the level of one standard deviation. The individual observables give the values listed in Table~\ref{tab:MHobs}: they are consistent with each other, except for the forward--backward asymmetry of $b$ quarks at LEP and the left--right asymmetry at SLD, whose determinations of the weak mixing angle differ by about 2.2 standard deviations, a tension that has persisted since the LEP era~\cite{Djouadi:2006rk}; see \S I.1.3.1. The $W$ mass now provides the most precise indirect determination of $\mH$.

\begin{table}[!h]
\begin{center}
\renewcommand{\arraystretch}{1.2}
\begin{tabular}{|l|c|c|}\hline
observable & measured value & $\mH$ [GeV] \\ \hline
$M_W$ & $80.3625\pm0.0077$ GeV & $112^{+21}_{-19}$ \\
$\bar s^2_\ell$ (hadron colliders) & $0.23149\pm0.00022$ & $114^{+69}_{-44}$ \\
$A_\ell$ (LEP) & $0.1465\pm0.0033$ & $140^{+190}_{-84}$ \\
$A_\ell$ (SLD) & $0.1513\pm0.0021$ & $36.7^{+31.4}_{-18.9}$ \\
$A_{FB}^b$ (LEP) & $0.0996\pm0.0016$ & $487^{+398}_{-212}$ \\ \hline
full electroweak fit & -- & $111^{+19}_{-17}$ \\
direct measurement & -- & $125.13\pm0.11$ \\ \hline
\end{tabular}
\caption{The measured values of the electroweak observables that are the most sensitive to $\mH$, and the Higgs mass obtained from each of them and from the full electroweak fit, compared with the direct measurement~\cite{PDG2026}.}
\label{tab:MHobs}
\end{center}
\vspace*{-8mm}
\end{table}

Once the Higgs mass is known, the electroweak fit is over--constrained and all the other observables are predicted. The most sensitive test is the $W$ boson mass, for which the SM predicts $M_W\simeq80.354$ GeV with an uncertainty of about 6 MeV from the input parameters, mainly $m_t$, and about 4 MeV from the missing higher orders~\cite{Awramik,PDG2026}. In 2022, the CDF collaboration reported a very precise measurement $M_W=80.4335\pm0.0094$ GeV~\cite{CDFMW}, but $7\sigma$ away from the SM prediction. Subsequent measurements by ATLAS, $M_W=80.3665\pm0.0159$ GeV~\cite{ATLASMW}, and CMS, $M_W=80.3602\pm0.0099$ GeV~\cite{CMSMW}, did not confirm it, and the combination of all measurements except the one of CDF gives $M_W=80.369\pm0.013$ GeV~\cite{MWcomb,PDG2026}, in agreement with the SM; the PDG world average, which does not include the CDF measurement, is the value $M_W=80.3625\pm0.0077$ GeV of Table~\ref{tab:SMinputs}. 

\begin{figure}[!h]
\begin{center}
\vspace*{-2mm}
\includegraphics[width=0.6\textwidth]{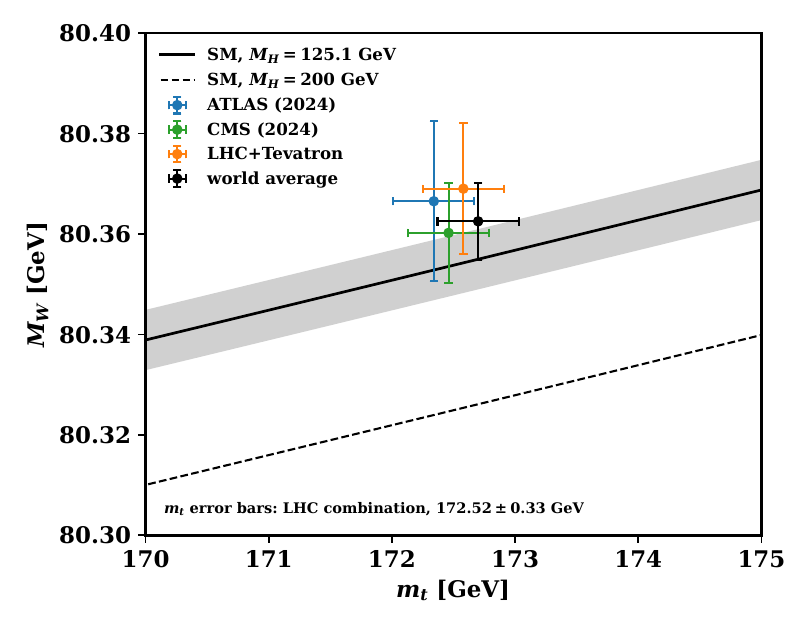}
\vspace*{-3mm}
\caption{The SM prediction for the $W$ boson mass as a function of the top quark mass, for $\mH=125.1$ GeV (the band shows the 6 MeV uncertainty) and $\mH=200$ GeV, obtained with the parameterization of Ref.~\cite{Awramik}, compared with the measurements of ATLAS~\cite{ATLASMW} and CMS~\cite{CMSMW}, with their combination with the Tevatron ones (without the CDF questionable measurement~\cite{MWcomb}), and with the world average~\cite{PDG2026}; the horizontal error bars correspond to the LHC combination $m_t=172.52\pm0.33$ GeV~\cite{topLHCcomb}.}
\vspace*{-9mm}
\label{fig:mw}
\end{center}
\end{figure}

The situation is illustrated in Fig.~\ref{fig:mw}, where the CDF value is not shown and where the SM prediction is displayed as a function of $m_t$ for $\mH=125.1$ GeV and, for comparison, for $\mH=200$ GeV; varying $\mH$ from 100 GeV to 1 TeV would decrease $M_W$ by about 100 MeV, while a variation of $m_t$ by 1 GeV changes it by about 6 MeV. The fit also predicts the top quark mass, $m_t=173.6\pm1.5$ GeV, mainly from the $W$ mass, in agreement with the direct measurements at the level of one standard deviation~\cite{PDG2026}. The values of the main input parameters were collected in Table~\ref{tab:SMinputs}.

In summary, twenty years after LEP, the agreement between the SM and the electroweak precision data, now including the measured Higgs mass, remains excellent. This is far from being trivial and it constitutes a definite success of the SM.

\subsubsection{Theoretical constraints and the stability of the vacuum}


Before the Higgs discovery, important constraints on the Higgs mass were derived from the requirement that the SM remains consistent up to a certain energy scale; see \S I.1.4. If the Higgs were heavier than about 1 TeV, the $W$ and $Z$ bosons would interact strongly with each other, and the scattering amplitudes of longitudinal gauge bosons would violate unitarity at high energies; imposing unitarity leads to the bound $\mH\lsim700$ GeV~\cite{LQT}. The quartic Higgs coupling $\lambda$, related to the Higgs mass by $\mH^2=2\lambda v^2$, grows logarithmically with the energy scale, and the requirement that it remains finite up to a cut--off scale $\Lambda$ at which new physics appears gives an upper bound on $\mH$, the triviality bound. A one--loop analysis~\cite{triviality} and lattice simulations~\cite{LuscherWeisz} gave $\mH\lsim630$ GeV for $\Lambda\sim\mH$, while extending the SM up to the Planck scale required $\mH\lsim180$ GeV~\cite{Hambye}. More generally, in any model in which the theory is weakly interacting up to the grand unification or Planck scale, the lighter Higgs should be lighter than about 200 GeV.

These constraints are now satisfied in the most economical way. With $\mH\approx125$ GeV, the Higgs boson unitarizes the longitudinal gauge boson scattering amplitudes, and the scattering of electroweak gauge bosons, which has been observed at the LHC, in particular in the same--sign $W^\pm W^\pm$ channel~\cite{VBSobs,VBSobs_2}, agrees with the SM predictions. The coupling $\lambda\simeq0.13$ remains perturbative up to the Planck scale, so that there is no Landau pole and no need for new physics below $M_P$ for the consistency of the theory. The question that remains is the opposite one: whether $\lambda$ remains positive.


Indeed, at one loop, the evolution of $\lambda$ with the energy scale $\mu$ is governed by the renormalization group equation, and is problematic. One obtains 
\begin{equation}
16\pi^2\,\frac{d\lambda}{d\log\mu}=24\lambda^2-6y_t^4+\frac38\left[2g_2^4+(g_2^2+g_1^2)^2\right]+\lambda\left(12y_t^2-9g_2^2-3g_1^2\right),
\label{eq:rgelambda}
\end{equation}
where $y_t=\sqrt2m_t/v$ is the top Yukawa coupling and $g_2,g_1$ the SU(2) and U(1) gauge couplings. For a small Higgs mass, the top quark term dominates and drives $\lambda$ to negative values; the scalar potential then develops a minimum at large field values that is deeper than the electroweak one, and the electroweak vacuum becomes unstable~\cite{triviality,Hambye,Sher,Weinberg:1976pe}. Once the Higgs boson was discovered and its mass measured, an immediate question was therefore whether the SM can be extrapolated up to the Planck scale with an absolutely stable vacuum. The analysis including the state--of--the--art corrections at NNLO~\cite{Degrassi,BezrukovStab,Casas:1994qy,Elias-Miro:2011sqh} gave for the condition of absolute stability, $\lambda(M_P)\geq0$, the simple form \cite{Degrassi}
\begin{equation}
\mH\geq129.6\ {\rm GeV}+1.8\times\frac{m_t^{\rm pole}-173.2\ {\rm GeV}}{0.9\ {\rm GeV}}-\frac12\times\frac{\alpha_s(M_Z)-0.1184}{0.0007}\pm1.0\ {\rm GeV}.
\label{eq:stab2012}
\end{equation}
Besides the theoretical uncertainty of $\pm1$ GeV, which was estimated to be between 1 and 6 GeV in different analyses~\cite{Degrassi,AlekhinDjouadiMoch}, the bound depends critically on two inputs: $\alpha_s$, with a world average $\alpha_s(M_Z)=0.1184\pm0.0007$ at the time, and the top quark pole mass, identified with the mass ``measured'' at the Tevatron (with a help from a Monte Carlo program), $m_t=173.2\pm0.9$ GeV. A change of $m_t$ by 1 GeV changes the bound by about 2 GeV. Allowing for a $2\sigma$ variation of $m_t$ alone, the bound became $\mH\gsim126$ GeV, i.e.\ exactly the central value of the Higgs mass measured with the LHC Run~I data at the time~\cite{Djouadi2014}.

\begin{figure}[!h]
\begin{center}
\includegraphics[width=0.6\textwidth]{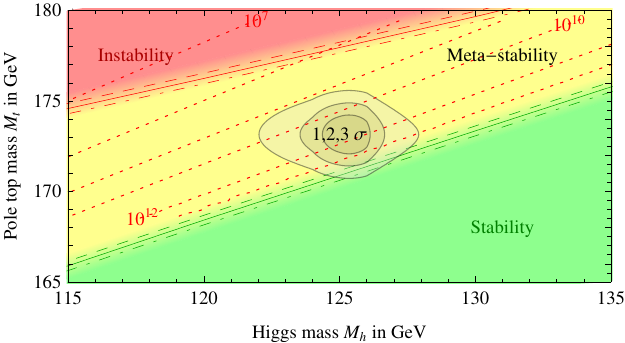}\\[3mm]
\includegraphics[width=0.99\textwidth,trim=90 194 90 422,clip]{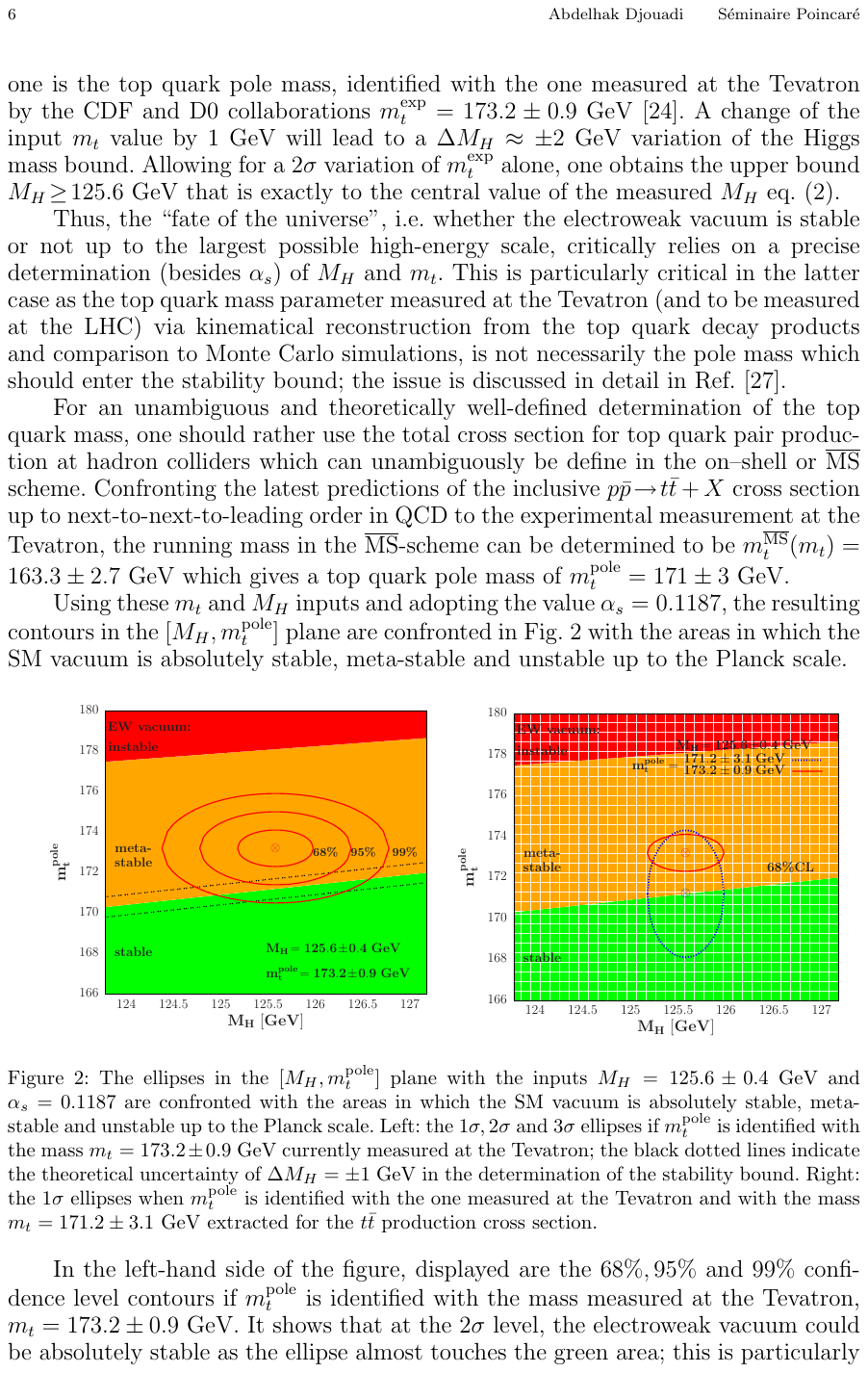}
\vspace*{-4mm}
\caption{Regions of absolute stability, metastability and instability of the SM vacuum in the $[\mH,m_t^{\rm pole}]$ plane as obtained after the discovery. Top: with the 1, 2 and 3$\sigma$ regions for the measured masses at the time, from Ref.~\cite{Degrassi}. Bottom: the ellipses for $\mH=125.6\pm0.4$ GeV and $\alpha_s=0.1187$; left: the 1, 2 and 3$\sigma$ ellipses when $m_t^{\rm pole}$ is identified with the Tevatron mass $m_t=173.2\pm0.9$ GeV, the dotted lines showing the theoretical uncertainty $\Delta\mH=\pm1$ GeV on the stability bound; right: the 1$\sigma$ ellipses for the Tevatron mass and for the pole mass $m_t^{\rm pole}=171.2\pm3.1$ GeV extracted from the $t\bar t$ cross section; from Refs.~\cite{AlekhinDjouadiMoch}.}
\label{fig:deadoralive}
\end{center}
\vspace*{-5mm}
\end{figure}

The ``fate of the universe'' thus depended critically on a precise determination of $\mH$ and $m_t$. In the latter case, the issue was particularly delicate, since the top quark mass measured at the Tevatron through the kinematical reconstruction of the top decay products and the comparison with Monte Carlo simulations is not necessarily the pole mass that enters the stability bound~\cite{AlekhinDjouadiMoch}. A theoretically cleaner determination is obtained from the total $t\bar t$ production cross section, which can be computed unambiguously in the on--shell or $\overline{\rm MS}$ schemes. Confronting the NNLO prediction with the measurement at the Tevatron gave the running mass $\bar m_t(\bar m_t)=163.3\pm2.7$ GeV, which corresponds to a pole mass $m_t^{\rm pole}=171.2\pm3.1$ GeV~\cite{AlekhinDjouadiMoch,Djouadi2014}. With this value, the central point was located almost exactly on the boundary between stability and metastability, but the uncertainty was too large to discriminate between the two possibilities. It was also pointed out that new physics at the Planck scale could affect the stability bound; see e.g. Ref.~~\cite{BranchinaMessina}. The situation at the time is summarized in Fig.~\ref{fig:deadoralive}: the measured Higgs mass lay right at the boundary between the regions of stability and metastability, and the conclusion depended on the identification of the top quark pole mass with the mass measured at the Tevatron (lower left panel) or with the mass extracted from the $t\bar t$ cross section (lower right panel).

The analysis has since been refined with the three--loop renormalization group equations and the NNLO matching of the $\overline{\rm MS}$ couplings to the physical masses~\cite{Buttazzo,Bednyakov}. The updated stability condition can be written as~\cite{Buttazzo}
\begin{equation}
\mH > 129.6\ {\rm GeV}+2.0\,(m_t^{\rm pole}-173.34\ {\rm GeV})-0.5\ {\rm GeV}\,\frac{\alpha_s(M_Z)-0.1184}{0.0007}\pm0.3\ {\rm GeV},
\label{eq:stab}
\end{equation}
with a reduced theoretical uncertainty. When $\lambda$ becomes negative, the electroweak vacuum is not necessarily unstable: it may be metastable, with a lifetime larger than the age of the universe. The probability of quantum tunneling towards the true minimum is controlled by the minimum value of $\lambda$; see e.g. Ref.~\cite{IsidoriRidolfiStrumia} for a discussion. 

\begin{figure}[!h]
\begin{center}
\hspace*{-6mm}
\centerline{
\includegraphics[width=0.52\textwidth]{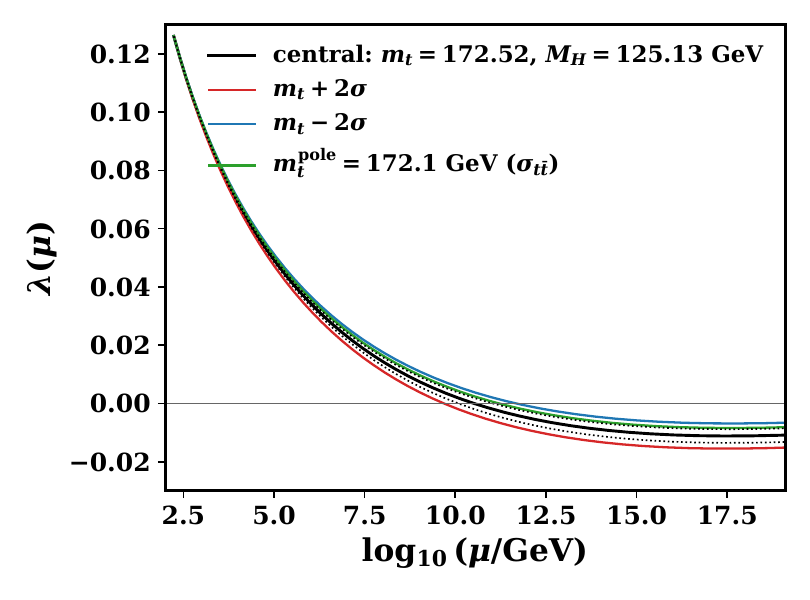}
\includegraphics[width=0.52\textwidth]{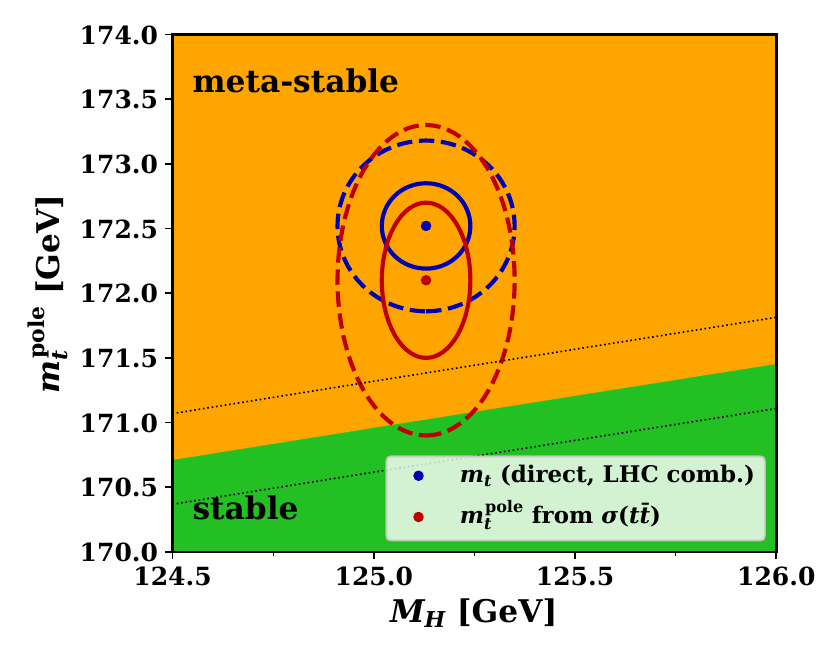}
}
\vspace*{-3mm}
\caption{Left: the running of the Higgs quartic coupling $\lambda(\mu)$ up to the Planck scale for $\mH=125.13$ GeV and $m_t=172.52$ GeV (black), with variations of $m_t$ by two standard deviations and of $\alpha_s$ by one standard deviation, and for the pole mass extracted from the $t\bar t$ cross section. Right: the regions of absolute stability, metastability and instability of the electroweak vacuum in the $[\mH,m_t^{\rm pole}]$ plane for $\alpha_s(M_Z)=0.1180$ (the dotted lines correspond to $\alpha_s=0.1180\pm0.0009$), with the 1$\sigma$ and 2$\sigma$ ellipses for the measured Higgs mass and the top mass from direct measurements (blue) and from the $t\bar t$ cross section (red). Two--loop running with NNLO matching~\cite{Buttazzo}, normalized to eq.~(\ref{eq:stab}).}
\label{fig:stab}
\vspace*{-1mm}
\end{center}
\end{figure}

We have updated this analysis with the present inputs of Table~\ref{tab:SMinputs}, solving the two--loop renormalization group equations with the NNLO matching conditions of Ref.~\cite{Buttazzo}. Our calculation reproduces $\lambda(M_P)$ of Ref.~\cite{Buttazzo} and its instability line; the stability line has been normalized to eq.~(\ref{eq:stab}), from which it differs by a few hundred MeV in $m_t$ because of the missing three--loop running. The running of $\lambda$ is shown in the left panel of Fig.~\ref{fig:stab} for $\mH\!=\!125.13$ GeV, $\alpha_s=0.1180$ and $m_t=172.52\pm0.33$ GeV. The coupling becomes negative at a scale of about $10^{10}$ GeV and reaches a minimum $\lambda_{\rm min}\simeq-0.011$ around $10^{17}$ GeV, remaining very close to zero up to the Planck scale. The right panel shows the regions of absolute stability, metastability and instability in the $[\mH,m_t^{\rm pole}]$ plane: for the measured $\mH$, absolute stability requires $m_t^{\rm pole}\lsim171$ GeV, while instability would require $m_t^{\rm pole}\gsim178$ GeV.
With the top mass from the direct measurements, $m_t=172.52\pm0.33$ GeV, the electroweak vacuum is metastable, about four standard deviations away from the stability line if only the experimental error is considered.

 As discussed above, this conclusion relies on the identification of the measured mass with the pole mass, which is uncertain by an amount of the order of the hadronic scale, usually estimated to a few hundred MeV. The mass that enters the stability analysis is the pole mass, which is related to the $\overline{\rm MS}$ mass that appears in the running couplings by a perturbative relation known to four loops in QCD. The mass determined from the kinematical reconstruction of the top decay products is, instead, a parameter of the Monte Carlo used in the analyses, whose relation to the pole mass is affected by non--perturbative effects. A theoretically cleaner determination is obtained from the total $t\bar t$ production cross section, which is computed at NNLO in QCD with soft--gluon resummation in a well--defined renormalization scheme, so that the measured rate can be translated directly into a value of the pole (or $\overline{\rm MS}$) mass. The present average of these determinations at the LHC is from~\cite{PDG2026}
\bea
m_t^{\rm pole}=172.1\pm0.6~{\rm GeV}\, ,
\label{eq:mtpole}
\eea
to be compared with the average of the direct measurements, $m_t=172.60\pm0.27$ GeV. Its uncertainty is five times smaller than in 2012, but the central value lies less than $2\sigma$  from the stability line, as shown by the red ellipses in Fig.~\ref{fig:stab}. The conclusion of Ref.~\cite{Djouadi2014} therefore still holds: a precise and theoretically unambiguous measurement of $m_t$ is needed to settle the question, as will be possible from a scan of the $t\bar t$ threshold at a future $e^+e^-$ collider.

A few remarks on the robustness of these results are in order. The quantity that determines the stability is the effective potential at large field values, which can be approximated by $V_{\rm eff}(\phi)\simeq\lambda_{\rm eff}(\phi)\,\frac14 \phi^4$, where the effective coupling $\lambda_{\rm eff}$ differs from the running $\overline{\rm MS}$ coupling $\lambda(\mu=\phi)$ by small corrections. The effective potential itself is gauge dependent, and so is the scale at which $\lambda_{\rm eff}$ turns negative, but the condition of stability, as well as the tunneling rate, are physical quantities that do not depend on the gauge~\cite{Buttazzo,AndreassenFrostSchwartz}. The dominant uncertainties are thus parametric, from $m_t$ and to a lesser extent $\alpha_s$, the theoretical uncertainty of the NNLO analysis on the $\mH$ bound being only a few hundred MeV.

The fact that these parameters lie so close to the boundary between stability and metastability is intriguing. Both the quartic coupling and its beta function nearly vanish at the Planck scale, a coincidence that has been interpreted as a hint of near--criticality, possibly connected to the physics at $M_P$  or to the dynamics of the early universe~\cite{Buttazzo}. If the vacuum is metastable, its lifetime is enormously larger than the age of the universe~\cite{AndreassenFrostSchwartz}, so that metastability is not in contradiction with our existence. However, the instability scale, about $10^{10}$ GeV, is below the scales at which inflation may have taken place, and the question arises whether the Higgs field could have been pushed into the unstable region at this early time. 

 As a final remark, these conclusions assume that the SM is valid up to the Planck scale: new physics at intermediate scales, for instance additional scalar fields coupled to the Higgs or higher--dimensional operators suppressed by the Planck scale, can modify them~\cite{BranchinaMessina}. A simple example is provided by an additional scalar field with a large mass and a coupling to the SM Higgs doublet, which will be discussed later: integrating it out generates a positive tree--level threshold correction to the Higgs quartic coupling, which can easily stabilize the potential~\cite{EliasMiro:2012ay,Lebedev}. Such a scalar may also play a role in cosmology, for instance in the context of inflation or of dark matter~\cite{EspinosaHiggstory,HiggsInflation,DMreview} and detailed studies have been made. 
 
 The question of the stability of the electroweak vacuum, which was neither thoroughly addressed nor taken very seriously at the time the two Tomes were written, has become one of the most interesting implications of the Higgs discovery and of its mass measurement.

\subsubsection{A complete spectrum and the fate of a fourth generation}

The most straightforward and obvious possible extension in the
context of the SM would have been a fourth generation of fermions
\cite{Belotsky:2002ym,Kribs:2007nz,Feng:2010gw,Denner:2011vt}. The simplest
version, a fourth family that behaves exactly like the first three ones\footnote{A renewed interest in this possibility especially came from the fact that a CP-violating phase in the SM with three generations could not account for some observed phenomena in $B$-meson physics just before the start of the LHC (and it definitely does not explain the baryon asymmetry in the universe); some work was devoted to a solution provided by a fourth generation; see e.g. Ref.  \cite{Hou:2008xd,Hou:2010mm}. },  was in fact completely and unambiguously ruled out by LHC data from the beginning \cite{DjouadiLenz,Kuflik:2012ai} but some variants have survived  until recently \cite{Bao:2013zua,Lee:2011jk}. Such a scenario is worth discussing  as
it incorporates many ingredients that appear in other viable scenarios,  and we
thus start this subsection by briefly summarizing it. 

In the extension of the SM with a fourth generation of fermions that we denote
by SM4, one simply needs to add to the SM fermion content with three generations two quarks $t'$ and $b'$, a charged lepton $e'$ and a neutrino $\nu'$, the latter with a right--handed component $\nu'_R$ so that it can be massive~\cite{Kribs:2007nz}, as required by the measurement of the invisible $Z$ boson width at LEP1, which allows only three light neutrino species: 
\begin{eqnarray}
{\rm SM4:} \quad \left( \begin{array}{c} \nu ' \\ e'^- \end{array} \right)_L \, , \ \  \nu'_R \, ,\ e'^-_R  \, , \ \  \left( \begin{array}{c} t' \\ b' \end{array} \right)_L,\ \ t'_R \, ,\ b'_R \; .
\end{eqnarray}
The $\nu'_R$  allows the fourth--generation neutrino to acquire a Dirac mass $m_{\nu'}=y_{\nu'}v/\sqrt2$ through its Yukawa coupling to the Higgs doublet, exactly as the other fermions of the SM\footnote{Being a SM singlet, the right--handed neutrino could also have a Majorana mass term. This would take us outside the SM, and we do not consider this possibility here; it would not change the conclusions below, which rely on the quark sector and on the charged lepton, as we will see shortly.}.

In the case in which the SM4 fermions mix with their SM light partners, 
two strong constraints should in principle apply on the new spectrum. First, the
fourth neutrino should be much heavier than those of the three first
generations, more specifically $m_{\nu'} \gsim \frac12 M_Z$, as required by the invisible  $Z$ width and, in the case of the charged lepton,  the
LEP2 bound  $m_{e'}\! \gsim\! 100$ GeV should apply \cite{Tanabashi:2018oca}.
Second, direct searches at the early LHC already excluded fourth--generation quarks with masses up to $m_{t'}, m_{b'} \! \approx \! 600$ GeV, close to the unitarity bound on heavy fermion masses
\cite{Chanowitz:1978mv,Aad:2012uu,Chatrchyan:2012fp}. Some of these constraints can be evaded if the mixing between the SM4 and SM fermions is forbidden by some symmetry. 

\begin{figure}[!h]
\vspace*{-2.7cm}
\mbox{\hspace*{-4.5cm}
\resizebox{1\textwidth}{!}{\includegraphics{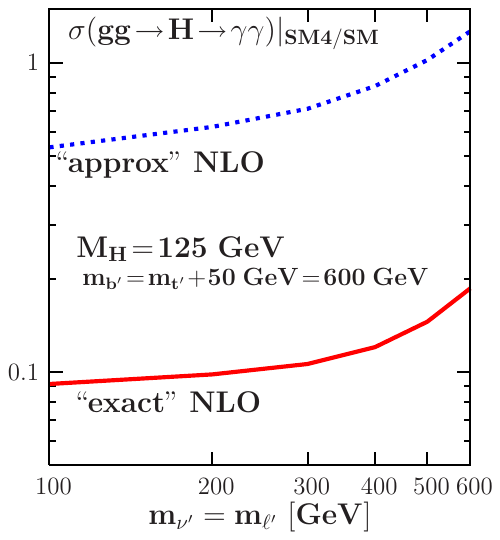}}\hspace*{-9cm}
\resizebox{1\textwidth}{!}{\includegraphics{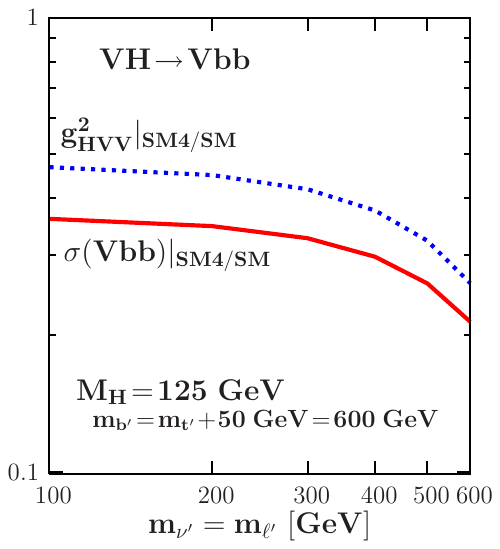}}
} 
\vspace*{-14cm} 
\caption[]{Left: $\sigma(gg\! \to\! H)\!\times\! {\rm BR}(  H\! \to\!
\gamma \gamma)|_{\rm SM4/SM}$ for a $125$ GeV Higgs as a function of
$m_{\nu'}\!=\!m_{\ell'}$ when the leading ${\cal O}(G_Fm_{f'}^2)$ 
corrections are  included naively  (``approx'' NLO) or in a way that mimics the exact  NLO results (``exact'' NLO). Right:  the $HVV$ coupling squared and the production times decay rate $\sigma(q\bar q\! \to\! VH)\!\times\! {\rm BR}(H\!\to\! b\bar b)$ in SM4, normalized to the SM values. The program HDECAY for SM4 has been used; from Ref.~\cite{DjouadiLenz}.} 
\label{fig:4th}
\vspace*{-.2cm}
\end{figure}

If the new fermions acquire masses through electroweak symmetry
breaking as in the SM, strong constraints can also be set on the SM4 scenario
from the measurements of the Higgs properties at the LHC. This is due to the
fact that in the loop induced $Hgg$ and $H\gamma\gamma$ couplings discussed in section 1.1.2, any heavy particle coupling to the Higgs proportionally to its mass, as it should be also the case in SM4, will not decouple from  the amplitudes and have a drastic impact.  In particular, for the  dominant $gg\to H$ production process, the additional $t'$ and $b'$ contributions increase the rate by an order of magnitude at leading order (LO). However, large ${\cal
O}(G_F m_{f'}^2)$ electroweak corrections affect these couplings
\cite{Djouadi:1994ge,Djouadi:1997rj,Passarino:2011kv,Denner:2011vt} resulting,
in the usual  SM4,  in a very strong suppression of the  $gg\to
H\!\to\! \gamma \gamma$ rate to the level where the channel becomes unobservable
at the LHC. To illustrate this feature, using a version of  {\tt HDECAY} for SM4 which
includes these NLO corrections, the  rate $\sigma(gg\!
\to\! H)\!\times\! {\rm BR}(  H\! \to\! \gamma \gamma)|_{\rm SM4/SM}$ for
$M_H\!=\!125$ GeV is shown as a function of $m_{\nu'}\!=\!m_{e'}$ for $m_{b'}\!=\!m_{t'}\!+ \!50\! = \!600\;$GeV in the left--hand panel of
Fig.~\ref{fig:4th}. It is a factor of 5 to 10 smaller than in
the SM despite the increase of $\sigma(gg\!\to\!  H)$ by a factor of $\approx
9$  in SM4. 

Besides gluon-fusion, there are other Higgs production channels which were also  probed by the LHC experiments at an early stage. In the scenario above, the Higgs decay signal strengths
measured in VBF and $HV$ production would have been an order of magnitude lower than in the SM 
because of the $H\to gg$ enhancement and thus, in total contradiction with the $\mu$ values measured at the time of the discovery and which were compatible with the SM at the level of a few 10\%. This was confirmed by the subsequent $5\sigma$ observation of the  Higgs boson in the $pp \to VH \to V b\bar b$ channel which is not affected by
any loop, except for those appearing in the NLO corrections which tend to suppress the rate, see Fig.~\ref{fig:4th} (right). The signal strengths measured by ATLAS and CMS at that time,  $\mu_{bb}\!= \!1.01\! \pm\! 0.20$ \cite{Aaboud:2018zhk} and $\mu_{bb}= 1.04 \pm 0.20$ \cite{Sirunyan:2018kst}, left no chance for the SM4 fermions scenario to survive.  



With the present data, the exclusion of a fourth generation is overwhelming, as a simple estimate shows. In SM4, both the gluon--fusion cross section and the $H\to gg$ partial width are enhanced by a factor of about nine with respect to the SM. The larger $H\to gg$ width increases the total width by about 60\%, and reduces the branching ratio for $H\to ZZ^*$, which is little affected otherwise, by the same factor. The rate for the ``golden'' channel $gg\to H\to ZZ^*\to4\ell$ is thus expected to be enhanced by a factor
\beq
\mu_{ZZ}^{\rm SM4}=\frac{\sigma(gg\to H)_{\rm SM4}}{\sigma(gg\to H)_{\rm SM}}\times\frac{\Gamma_H^{\rm SM}}{\Gamma_H^{\rm SM4}}\simeq\frac{8.7}{1.62}\simeq5.3,
\label{eq:muSM4}
\eeq
compared to the SM. The signal strength in this channel, which is dominated by gluon fusion, is now measured at the LHC to be compatible with $\mu=1$ with an accuracy of about 10\%~\cite{ATLASNature,CMSNature}: the SM4 prediction is thus excluded at the level of some 40 standard deviations in this channel alone. In the $\gamma\gamma$ channel, where SM4 predicts a signal strength of only 0.1--0.2 once the NLO electroweak corrections are included, the measured value is again compatible with unity within about 10\%, which gives an exclusion of about eight standard deviations; the $VH\to Vb\bar b$ channel, suppressed to 0.2--0.3 in SM4, adds several more.

The measurements of the Higgs couplings performed since then, with a precision that now reaches five to ten percent for the couplings to gauge bosons and third generation fermions and for the loop--induced couplings to gluons and photons~\cite{ATLASNature,CMSNature,ATLASPhysRep}, have closed the remaining loopholes. Any new chiral fermion that acquires its mass from the SM Higgs field, whether in a complete fourth generation or not, would modify the $Hgg$ and $H\gamma\gamma$ couplings by an amount that is independent of its mass, and is therefore excluded~\cite{DjouadiLenz,Kuflik:2012ai,Eberhardt}. 

Hence, new heavy fermions can only exist if their masses are not generated by the Higgs mechanism, as is the case for vector--like quarks and leptons. Indeed, the spectrum can be extended in a theoretically consistent and renormalizable way, while evading the former stringent constraints, with vector-like fermions (VLFs). As these will appear in several places in this review, we briefly describe them here~\cite{delAguila:2000rc,Aguilar-Saavedra:2013qpa}. A ``family'' of VLFs can be defined as a set of states composed by two ${\rm SU(2)_L}$ singlets and one ${\rm
SU(2)_L}$ doublet, all of them belonging to a same representation $R_c$ of SU(3)
and with a hypercharge $Y$ which reads
\begin{eqnarray}
{\cal D}_{L,R}  \sim (R_c, 2, Y\!-\! 1/2)~, \quad   
U^\prime_{L,R} \sim  (R_c, 1, Y)~,~ \quad 
D^\prime_{L,R} \sim  (R_c, 1, Y\!-\!1)~.
 \label{general-VL-family}
\end{eqnarray}
In this setup, a VLF family can be described, in terms of the SM Higgs field 
$\Phi$ and the decomposition for the SU(2) doublets ${\cal D}_{L,R}\equiv \begin{pmatrix} U & D \end{pmatrix}^T_{L,R}$, by the Lagrangian 
~\cite{Angelescu:2015kga}
\begin{align}
{\cal L}_{\rm VLF}  \! \supset \! y^U_R \bar{\cal D}_L \tilde{\Phi} U^\prime_R \!+ \! y^U_L \bar U_L^\prime  \tilde{\Phi}^\dagger {\cal D}_R \!+\! y^D_R \bar{\cal D}_L \Phi D_R^\prime \!+\! y^D_L \bar D_L^\prime \Phi^\dagger {\cal D}_R \!+\!m_{Q} \bar{{\cal D}_L} {\cal D}_R 
\!+\! m_U \bar U_L^\prime U_R^\prime \!+\!m_D \bar D_L^\prime D_R^\prime \! \, .
\end{align}
Hence, the VLFs interact with the Higgs field but they get explicit mass terms; they can share the same quantum numbers as SM fermions and, thus, can mix with them. Indeed, after EWSB, the Yukawa couplings generate off--diagonal entries in the VLF mass matrices, e.g.\ ${\cal M}_U=\big(\begin{smallmatrix} m_Q & y^U_Rv/\sqrt2 \\ y^U_Lv/\sqrt2 & m_U\end{smallmatrix}\big)$ in the basis $(U,U^\prime)$, whose diagonalization gives the physical masses $m_{F_i}$ and the Higgs couplings $g_{HF_iF_i}$. Three features will be relevant later~\cite{Angelescu:2015kga,Angelescu:2015uiz}. 

$(i)$ Contrary to chiral fermions, VLFs decouple: from the low--energy theorem~\cite{Ellis:1975ap,Shifman:1979eb,Kniehl:1995tn}, their contribution to the $Hgg$ and $H\gamma\gamma$ amplitudes, relative to that of a chiral fermion, is $\partial\log\det{\cal M}_U/\partial\log v\simeq -y^U_Ly^U_Rv^2/(m_Qm_U)$. Heavy VLFs with large Yukawa couplings thus leave the $h$ couplings SM--like, while precise measurements of ratios such as $\Gamma(H\to\gamma\gamma)/\Gamma(H\to ZZ^*)$ probe VLQ masses of several TeV~\cite{Angelescu:2015kga}. The mixing with the SM quarks lets the VLQs decay into a $W$, $Z$ or $H$ boson and a quark, e.g.\ with ${\rm BR}(T\to bW,tZ,tH)\simeq 1/2,1/4,1/4$ for a singlet top partner, see \S\ref{sec:FCChh-BSM}.

$(ii)$ A new scalar $\Phi=H/A$ coupled to VLFs acquires loop--induced couplings to gluons and photons that depend on the form factors $A^\Phi_{1/2}$ given earlier (later) for $H(A)$,
\[{\cal A}(\Phi gg)\propto\sum_F g_{\Phi FF}\frac{v}{m_F}A^\Phi_{1/2}(\tau_F)~~{\rm and}~~ {\cal A}(\Phi\gamma\gamma)\propto\sum_F N_c^FQ_F^2\,g_{\Phi FF}\frac{v}{m_F}A^\Phi_{1/2}(\tau_F)\, , \]
with $\tau_F=M_\Phi^2/4m_F^2$. As $A^H_{1/2}\to\frac43$ and $A^A_{1/2}\to2$ for heavy fermions, with maximal values near $m_F\approx\frac12 M_\Phi$, they can be strongly enhanced by large charges, several families and masses near threshold, while the Higgs couplings are kept SM--like by cancellations~\cite{Angelescu:2015uiz}; see \S\ref{sec:2.1.3}.

$(iii)$ Large VLF Yukawa couplings drive the Higgs quartic coupling to negative values at high scales and VLF mass splittings contribute to the $T$ parameter, which constrains the spectrum, e.g.\ when the lightest neutral vector--like lepton is the DM; see \S\ref{sec:2.5.3}.

\clearpage


\subsection{Precision Higgs measurements at the LHC}
\label{sec:1.4}

The detailed study of the properties of the Higgs boson is now the territory of the experimental collaborations, and we will definitely leave them the lead. The ATLAS and CMS collaborations have just released two enormous volumes, which summarize all their Higgs measurements with the full Run~II data set, about 140 fb$^{-1}$ per experiment at $\sqrt s=13$ TeV, and some first Run~III results at 13.6 TeV~\cite{ATLASlegacy2026,CMScomb2026}. These volumes should be considered as their legacy, in the same way as the combinations of the ATLAS and CMS measurements of the Higgs mass and couplings with the Run~I data~\cite{Aad:2015zhl,ATLAS:2016neq} were the legacy of the first run, and they update and extend the ``ten years after'' summaries published in 2022~\cite{ATLASNature,CMSNature}. Comprehensive summaries of the theoretical and experimental status are also given, and regularly updated, in the Higgs reviews of the Particle Data Group~\cite{PDGHiggs2024,PDGHiggs2026}. 

Here, we will thus simply summarize the results and attempt to  put them in a theoretical perspective, and add some complementary remarks that are not made in these reports. We will first discuss the Higgs signal strengths and the coupling modifiers, that we will interpret mostly in the so-called $\kappa$ framework~\cite{LHCHiggsCrossSectionWorkingGroup:2012nn}. We then move to the determination of the Higgs width either directly through interference effects or indirectly through the signal strengths. We then comment on the  search for invisible  Higgs decays which were not discussed in the experimental reports and the issue of the Higgs spin-parity quantum numbers where  we summarize the results of the tests on the couplings to weak bosons and fermions. Finally,  the first results on the constraints on the Higgs self-couplings will be reviewed.

To do this properly, we first recall the theoretical predictions for the Higgs production cross sections and decay branching ratios which, since the discovery, have been further improved. Two tables summarize the reference values used during the Run~II and III Higgs campaigns. The branching ratios recommended by the LHCHWG \cite{YR4} are given in Table~\ref{tab:BR}, together with the total width; the Yukawa--induced part of the $H \! \to \! s\bar s$ decay was recently added~\cite{HdecayUpdate}. Since the Higgs discovery, the overall theoretical and parametric uncertainties on the  ratios have been reduced and now range from about 1\% for the main channels to 5\% for $H\! \to \! gg$ and $H\! \to \! c\bar c$~\cite{YR4,HdecayUpdate}. But the present reference values did not vary much.

The production cross sections at the Run~II and Run~III energies of 13 TeV \cite{YR4} and  13.6 TeV~\cite{LHCHWG136} are given in Table~\ref{tab:xs}; they are based on the N$^3$LO QCD calculation for gluon fusion, (approximate) NNLO QCD for VBF and $VH$ production and NLO QCD for $t\bar tH$, all with NLO electroweak corrections~\cite{BeenakkerttH,BeenakkerttH_2,ReinaDawsonttH,Dawson:2003zu,Bolzoni:2010xr,Cacciari:2015jma,CiccoliniDennerDittmaier,CiccoliniDennerDittmaier_2,Han:1992hr}. As the difference in energy is small, the cross sections are effected by approximately the same theoretical uncertainties. 
Compared to the time of the discovery, the  uncertainty on the gluon--fusion cross section has been reduced by a factor of two, and those of the subleading processes are known with a precision of a few percent.


\begin{table}[!h]
\begin{center}
\renewcommand{\arraystretch}{1.25}
\begin{tabular}{|l|c||l|c|}\hline
channel & BR & channel & BR \\ \hline
$H\to b\bar b$ & $5.82\times10^{-1}$ ($\pm1.7\%$) & $H\to ZZ^*$ & $2.62\times10^{-2}$ ($\pm2.2\%$) \\
$H\to WW^*$ & $2.14\times10^{-1}$ ($\pm2.2\%$) & $H\to\gamma\gamma$ & $2.27\times10^{-3}$ ($\pm2.8\%$) \\
$H\to gg$ & $8.18\times10^{-2}$ ($\pm7.2\%$) & $H\to Z\gamma$ & $1.53\times10^{-3}$ ($\pm6.9\%$) \\
$H\to\tau^+\tau^-$ & $6.27\times10^{-2}$ ($\pm2.3\%$) & $H\to\mu^+\mu^-$ & $2.18\times10^{-4}$ ($\pm2.4\%$) \\
$H\to c\bar c$ & $2.89\times10^{-2}$ ($^{+6.6\%}_{-2.8\%}$) & $H\to s\bar s$ & $\approx2\times10^{-4}$ \\ \hline
\multicolumn{4}{|c|}{total width: $\Gamma_H=4.10\pm0.06$ MeV} \\ \hline
\end{tabular}
\caption{The present reference values of the SM Higgs branching ratios for $\mH=125$ GeV and their relative uncertainties, which include the missing higher--order corrections and the uncertainties on the input parameters, as obtained by the LHCHWG~\cite{YR4,PDG2026}, together with the total width~\cite{PDG2026}; the $H\to s\bar s$ value is from Ref.~\cite{HdecayUpdate}.}
\label{tab:BR}
\end{center}
\vspace*{-2mm}
\end{table}

\begin{table}[!h]
\begin{center}
\renewcommand{\arraystretch}{1.25}
\begin{tabular}{|l|c|c|c|c|c|}\hline
process & $\sigma_{13}$ [pb] & $\sigma_{13.6}$ [pb] & scale & PDF+$\alpha_s$ & total \\ \hline
$gg\to H$ & 48.51 & 52.17 & $^{+4.6}_{-6.7}\%$ & $\pm3.2\%$ & $^{+5.6}_{-7.4}\%$ \\
$qq\to qqH$ & 3.779 & 4.075 & $^{+0.4}_{-0.3}\%$ & $\pm2.1\%$ & $^{+2.1}_{-2.1}\%$ \\
$q\bar q\to WH$ & 1.370 & 1.453 & $^{+0.5}_{-0.7}\%$ & $\pm1.9\%$ & $^{+2.0}_{-2.0}\%$ \\
$pp\to ZH$ & 0.882 & 0.942 & $^{+3.8}_{-3.1}\%$ & $\pm1.6\%$ & $^{+4.1}_{-3.5}\%$ \\
$pp\to t\bar tH$ & 0.507 & 0.569 & $^{+5.8}_{-9.2}\%$ & $\pm3.6\%$ & $^{+6.8}_{-9.9}\%$ \\
$pp\to b\bar bH$ & 0.486 & 0.526 & -- & -- & $^{+20.2}_{-23.9}\%$ \\
$pp\to tH$ & 0.092 & 0.104 & $^{+6.1}_{-13.1}\%$ & $\pm4.1\%$ & $^{+7.4}_{-13.7}\%$ \\ \hline
\end{tabular}
\caption{The SM Higgs production cross sections at the energies of $\sqrt s=13$ TeV for Run~II ~\cite{YR4} and $\sqrt s=13.6$ TeV for Run~III~\cite{LHCHWG136}, for $\mH=125.09$ GeV. The scale and PDF+$\alpha_s$ uncertainties are those at 13 TeV, which are practically identical at 13.6 TeV; the total uncertainty is obtained by adding the two in quadrature. For $b\bar bH$, the total uncertainty is from Ref.~\cite{YR4} while for $tH$, it is the linear sum of those of its three  subchannels. 
}
\label{tab:xs}
\end{center}
\end{table}

\subsubsection{Determination of the Higgs couplings} 
\label{sec:1.4.1}

To interpret the measurements of the Higgs cross sections and the branching ratios in terms of the Higgs couplings to gauge bosons and fermions, and to  search for possible deviations from their standard values, it is convenient to use the signal strength modifiers $\mu$. The latter measures the rate of a given Higgs production process $i$ followed by the decay into a final state $f$, relative to its SM prediction
\beq
\mu_{if}=\frac{\sigma_i\times{\rm BR}_f}{\sigma_i^{\rm SM}\times{\rm BR}_f^{\rm SM}}\, ,
\label{eq:muif}
\eeq
the SM value corresponding to $\mu_{if}=1$. Since only the products of cross sections and branching ratios are accessible at a hadron collider, additional assumptions are needed to extract the individual factors: the production cross sections $\sigma_i$ can be measured assuming SM branching ratios, the branching ratios ${\rm BR}_f$ assuming SM cross sections, and the inclusive signal strength $\mu$ assumes a common scaling of all processes. The measurements of all channels are combined in a global likelihood, in which the systematic uncertainties are treated as nuisance parameters correlated across channels when appropriate~\cite{ATLASlegacy2026,CMScomb2026}.

To interpret these measurements in terms of Higgs couplings, one can use the coupling modifier framework~\cite{YR3} in which each Higgs coupling to a SM particle $j$ is multiplied by a factor $\kappa_j$, $g_{Hjj}=\kappa_j\,g_{Hjj}^{\rm SM}$, the tensor structure of the couplings being that of the SM. In the narrow width approximation, the rate of a given channel then reads
\beq
\sigma_i\times{\rm BR}_f=\sigma_i^{\rm SM}\,{\rm BR}_f^{\rm SM}\,\frac{\kappa_i^2\,\kappa_f^2}{\kappa_H^2}\, ,\qquad \kappa_H^2\equiv\frac{\Gamma_H}{\Gamma_H^{\rm SM}}=\sum_j{\rm BR}_j^{\rm SM}\,\kappa_j^2\, ,
\label{eq:kappaframework}
\eeq
where $\kappa_i^2$ and $\kappa_f^2$ are the scaling factors of the production cross section and of the partial decay width, and $\kappa_H^2$ that of the total width when no new decay channel is open. For tree--level processes, the scaling factors are simply the squares of the corresponding $\kappa$'s, for instance $\sigma(t\bar tH)\propto\kappa_t^2$ and $\Gamma(H\to b\bar b)\propto\kappa_b^2$. For processes involving several diagrams or loops, they are combinations of the fundamental coupling modifiers that follow from the amplitudes discussed in \S\ref{sec:1.1}~\cite{LHCHiggsCrossSectionWorkingGroup:2012nn}. For $\mH=125.38$ GeV, the dominant terms are~\cite{CMScomb2026}
\begin{eqnarray}
\kappa_g^2&\simeq&1.04\,\kappa_t^2+0.002\,\kappa_b^2-0.038\,\kappa_t\kappa_b\, , \nonumber \\
\kappa_\gamma^2&\simeq&1.59\,\kappa_W^2+0.07\,\kappa_t^2-0.67\,\kappa_W\kappa_t\, , \nonumber \\
\kappa_{Z\gamma}^2&\simeq&1.12\,\kappa_W^2+0.003\,\kappa_t^2-0.12\,\kappa_W\kappa_t\, , \nonumber \\
\kappa_{\rm VBF}^2&\simeq&0.73\,\kappa_W^2+0.27\,\kappa_Z^2\, , \nonumber \\
\kappa_{gg\to ZH}^2&\simeq&2.46\,\kappa_Z^2+0.46\,\kappa_t^2-1.90\,\kappa_Z\kappa_t\, ,  \nonumber \\ 
\kappa_{tHq}^2&\simeq&2.63\,\kappa_t^2+3.58\,\kappa_W^2-5.21\, \kappa_t\kappa_W\, , \\ \nonumber
\kappa_{tHW}^2 & \simeq & 2.91\,\kappa_t^2+2.31\,\kappa_W^2-4.22\,\kappa_t\kappa_W\, , \nonumber \\
\kappa_H^2&\simeq&0.58\,\kappa_b^2+0.22\,\kappa_W^2+0.08\,\kappa_g^2+0.06\,\kappa_\tau^2+0.03\,\kappa_Z^2+0.03\,\kappa_c^2+\cdots. \nonumber
\label{eq:kappasresolved}
\end{eqnarray}
The interference terms are a direct consequence of the structure of the amplitudes: the destructive interference between the $W$ and top loops in $H\to\gamma\gamma$, and between the diagrams in which the Higgs boson is emitted from the top quark and from the $W$ boson in single top production, make these processes sensitive to the relative sign of $\kappa_t$ and $\kappa_W$; the large destructive interference in $tH$ production is the reason for its small SM cross section, which would increase by an order of magnitude for $\kappa_t=-\kappa_W$. In the presence of new physics, the loop--induced couplings $\kappa_g$, $\kappa_\gamma$ and $\kappa_{Z\gamma}$ may receive additional contributions from new particles and are then treated as free parameters (the ``effective'' parameterization), and new decay channels may increase the total width, $\Gamma_H=\kappa_H^2\,\Gamma_H^{\rm SM}/(1-B_{\rm inv}-B_{\rm u})$, where $B_{\rm inv}$ and $B_{\rm u}$ are the branching ratios into invisible final states, discussed in the next subsection.


The $\kappa$ framework is simple and transparent, and it is the natural language to present the measurements of the Higgs couplings~\cite{YR3,YR4}. It has, however, two limitations. First, it is not a consistent quantum field theory: rescaling individual couplings breaks the gauge invariance of the SM, spoils the delicate cancellations that ensure the unitarity of the amplitudes at high energies, and does not allow the higher--order corrections to be computed in a consistent way. Second, it only rescales the total rates, and cannot describe new physics effects that modify the kinematical distributions, for instance through momentum--dependent couplings. 

These limitations are lifted in the SM effective field theory (SMEFT)~\cite{BuchmullerWyler,Warsaw}, in which new physics at a scale $\Lambda$ well above the electroweak scale is described by a series of higher--dimensional operators built from the SM fields and respecting the SM gauge symmetries,
\beq
{\cal L}_{\rm SMEFT}={\cal L}_{\rm SM}+\sum_i\frac{c_i}{\Lambda^2}\,{\cal O}_i+{\cal O}\left(\frac{1}{\Lambda^4}\right),
\label{eq:SMEFT}
\eeq
where, apart from the lepton--number violating operator of dimension five, the leading effects come from the operators of dimension six~\cite{Warsaw,BrivioTrott}. In the so--called Warsaw basis~\cite{Warsaw}, there are 59 such operators for one fermion generation (2499 with the full flavor structure), but only a handful of them affect the Higgs observables at tree level~\cite{DawsonEnglertPlehn,BrivioTrott}:
\begin{eqnarray}
&&{\cal O}_{H\Box}=(\Phi^\dagger\Phi)\Box(\Phi^\dagger\Phi)\, ,\quad {\cal O}_{HD}=(\Phi^\dagger D_\mu\Phi)^*(\Phi^\dagger D^\mu\Phi)\, ,\quad {\cal O}_{H}=(\Phi^\dagger\Phi)^3\, , \nonumber \\
&&{\cal O}_{fH}=(\Phi^\dagger\Phi)(\bar F_L f_R\Phi)\, ,\quad {\cal O}_{HG}=\Phi^\dagger\Phi\,G^a_{\mu\nu}G^{a\mu\nu}\, ,\quad {\cal O}_{HW}=\Phi^\dagger\Phi\,W^a_{\mu\nu}W^{a\mu\nu}\, , \nonumber \\
&&{\cal O}_{HB}=\Phi^\dagger\Phi\,B_{\mu\nu}B^{\mu\nu}\, ,\quad {\cal O}_{HWB}=\Phi^\dagger\tau^a\Phi\,W^a_{\mu\nu}B^{\mu\nu}\, ,
\label{eq:SMEFTops}
\end{eqnarray}
together with the operators that modify the couplings of the gauge bosons to fermions, ${\cal O}_{Hq}$, ${\cal O}_{Hl}$, etc., which are mainly constrained by the electroweak precision data, and the CP--odd operators discussed below. Their effects can be understood simply. The operators ${\cal O}_{H\Box}$ and ${\cal O}_{HD}$ modify the kinetic term of the Higgs field; after the canonical normalization of the field, $H\to H(1+c_{H,{\rm kin}})$ with $c_{H,{\rm kin}}=(c_{H\Box}-\frac14 c_{HD})v^2/\Lambda^2$, all Higgs couplings are rescaled by a universal factor, and ${\cal O}_{HD}$ also contributes to the $\rho$ parameter. The operators ${\cal O}_{fH}$ shift the Yukawa couplings independently of the fermion masses, so that the relation $g_{Hff}=m_f/v$ is lost. The operator ${\cal O}_H$ modifies the scalar potential and hence the Higgs self--couplings, see below. Finally, the operators ${\cal O}_{HG}$, ${\cal O}_{HW}$, ${\cal O}_{HB}$ and ${\cal O}_{HWB}$ generate contact interactions $HG_{\mu\nu}G^{\mu\nu}$, $HF_{\mu\nu}F^{\mu\nu}$, $HZ_{\mu\nu}F^{\mu\nu}$ and $HV_{\mu\nu}V^{\mu\nu}$ with a tensor structure different from that of the SM. At leading order and for the inclusive rates, the correspondence with the $\kappa$ framework then reads, schematically,
\beq
\kappa_V\simeq1+c_{H,{\rm kin}}+\cdots\, ,\   \kappa_f\simeq1+c_{H,{\rm kin}}-\frac{v^2}{\Lambda^2}\,\frac{v\,c_{fH}}{\sqrt2\,m_f}\, ,\ \kappa_g\simeq\kappa_g^{\rm SM}(\kappa_t,\kappa_b)+\frac{12\pi}{\alpha_s}\,\frac{v^2}{\Lambda^2}\,c_{HG}\, ,
\label{eq:SMEFTkappa}
\eeq
and similarly for $\kappa_\gamma$ and $\kappa_{Z\gamma}$ in terms of combinations of $c_{HW}$, $c_{HB}$ and $c_{HWB}$; the dots stand for terms that depend on the choice of input parameters. The contact contributions to the loop--induced couplings are enhanced by the inverse of the SM loop factor, which makes the $gg\! \to \! H$ and $H\!\to\! \gamma\gamma,  Z\gamma$ rates sensitive to these operators at the per--mille level. 

The genuine novelty of the SMEFT, however, is the momentum dependence of the contact interactions, which modifies the kinematical distributions, for instance the transverse momentum of the Higgs boson or the invariant mass of the $VH$ system; this is why the experiments measure the cross sections in the bins of the simplified template cross section framework, which are then interpreted in terms of the Wilson coefficients $c_i$~\cite{Warsaw,BrivioTrott}. In these interpretations, the observables are usually expanded to first order in $1/\Lambda^2$, keeping only the interference of the SMEFT amplitude with the SM one, and the difference with the results including the squared terms gives an estimate of the uncertainty due to the truncation of the expansion. The SMEFT also provides the framework in which the Higgs measurements can be combined with the electroweak precision data, the diboson and top quark measurements and the flavor observables in global fits~\cite{deBlas:2019rxi,BlasEW2026,Ellis:2020unq,Contino:2013kra,Elias-Miro:2013mua,Pomarol:2013zra,deBlasSMEFT,Falkowski:2013dza,Ellis:2013lra,Belanger:2013xza,Giardino:2013bma,Ellis:2018gqa,Ethier:2021bye}. As this subject is now the topic of many dedicated reviews~\cite{DawsonEnglertPlehn,BrivioTrott,Isidori:2023pyp}, we will not consider it further, except for a few results of the experimental collaborations.


Using the signal strengths and coupling modifiers defined above, we now summarize the experimental results. With the full Run~II data, the inclusive signal strength is measured to be~\cite{ATLASlegacy2026,CMScomb2026}
\bea
{\rm ATLAS}:\ \mu=0.990^{+0.053}_{-0.051}\, ,\qquad {\rm CMS}:\ \mu=1.014^{+0.055}_{-0.053}\, ,
\label{eq:muincl}
\eea
the latter for $\mH=125.38$ GeV. Both results are in excellent agreement with the SM, with $p$--values of 77\% and 80\%, respectively, and they improve on the values $\mu=1.05\pm0.06$ and $\mu=1.002\pm0.057$ published by ATLAS and CMS in 2022~\cite{ATLASNature,CMSNature}. The decomposition of the uncertainty is instructive: for ATLAS, $\mu=0.990\pm0.027\,({\rm stat})\pm0.024\,({\rm exp})\, \pm 0.036\,({\rm sig.\ th})\, \pm 0.016 \,({\rm bkg.\ th})$, and similarly for CMS, where the theoretical uncertainty amounts to $\pm 0.04$. The largest component is now the theoretical uncertainty on the signal, dominated by the missing higher--order QCD corrections and the parton showers modeling. The precision of the Higgs measurements is thus limited by the theoretical predictions discussed in \S\ref{sec:1.1}, a situation that will become more acute at the high--luminosity LHC.

\begin{figure}[!h]
\vspace*{-1mm}
\centering
\begin{minipage}[c]{0.53\textwidth}\centering\includegraphics[width=\textwidth]{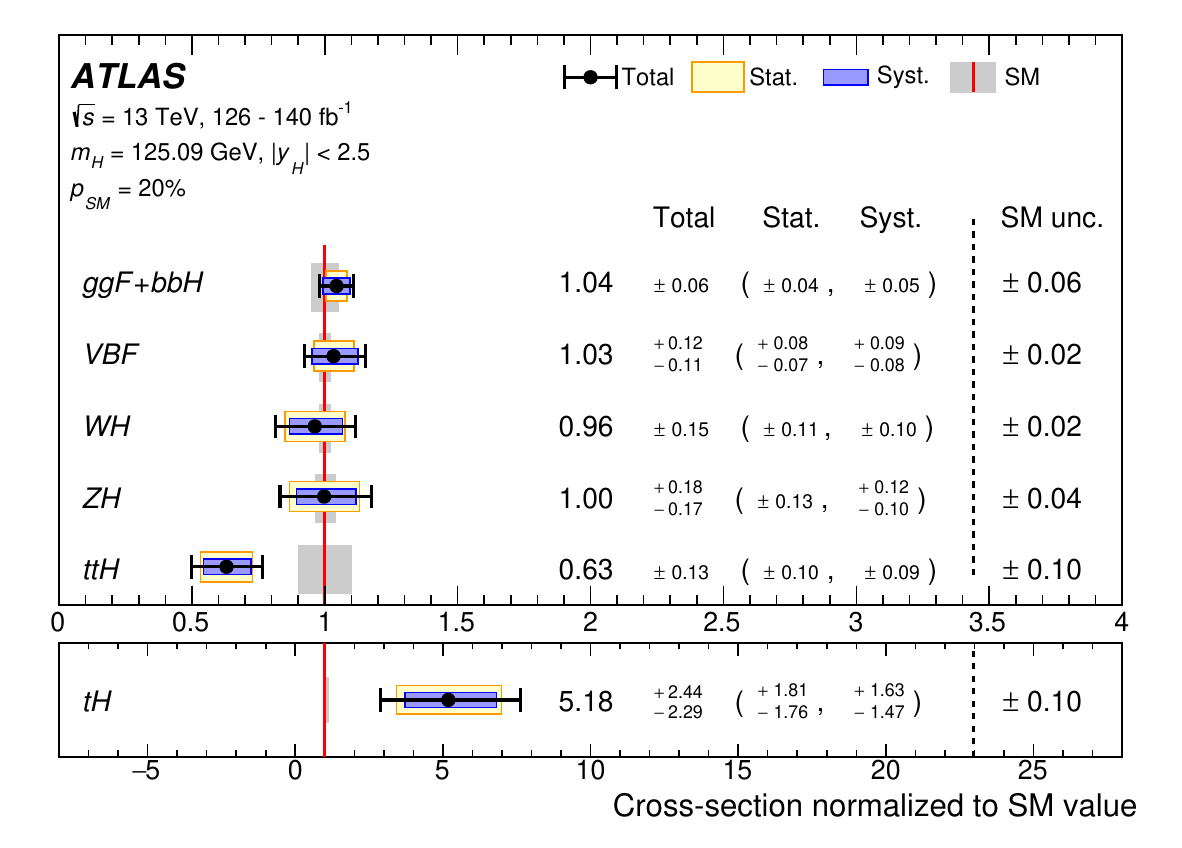}\end{minipage}\hfill
\begin{minipage}[c]{0.47\textwidth}\centering\includegraphics[width=\textwidth]{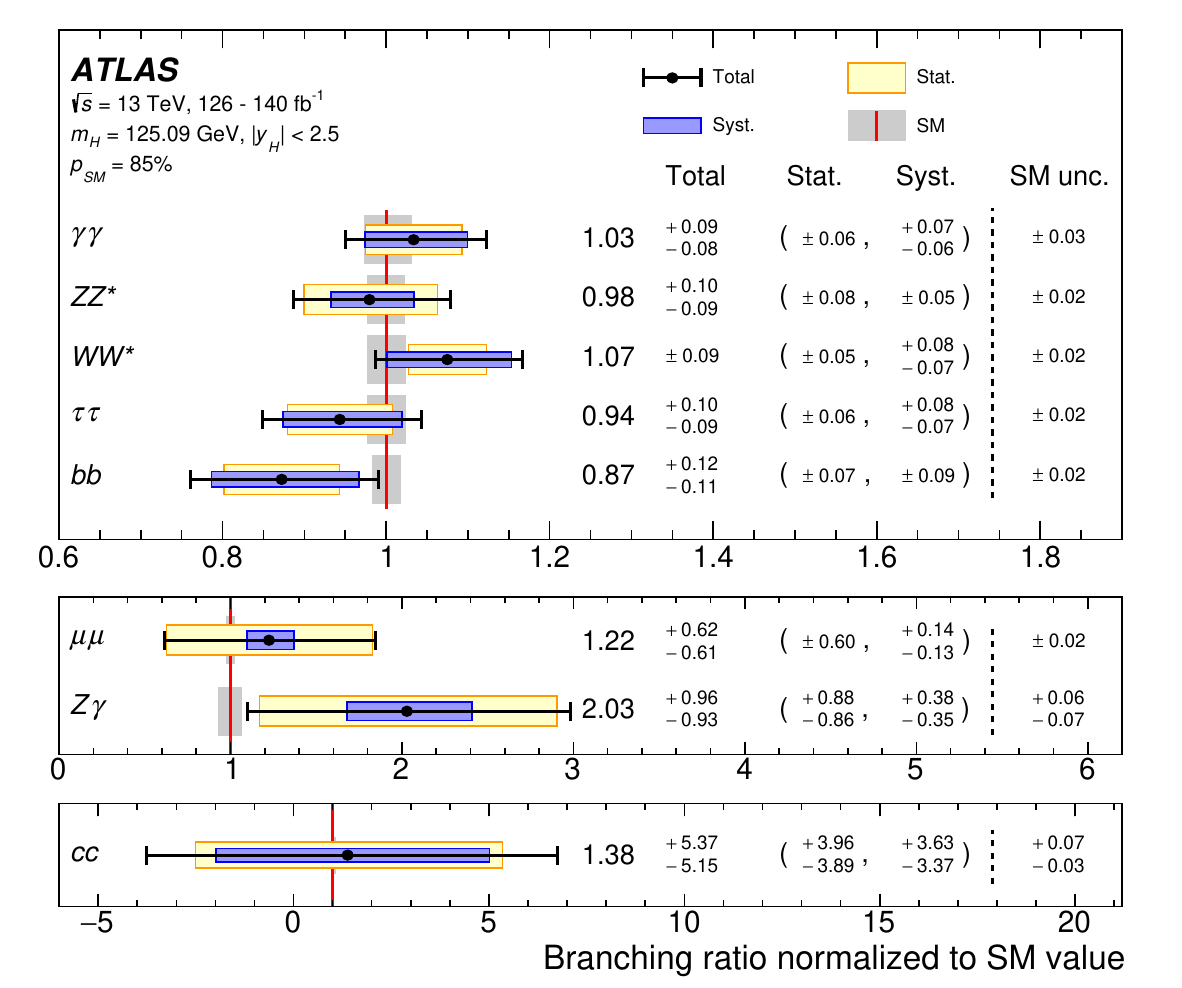}\end{minipage}
\caption{Left: the cross sections of the main Higgs production modes, relative to their SM predictions, assuming SM branching ratios ($b\bar bH$ is included in gluon fusion). Right: the branching ratios in the $\gamma\gamma$, $ZZ^*$, $WW^*$, $\tau\tau$, $b\bar b$, $\mu\mu$, $Z\gamma$ and $c\bar c$ channels, relative to their SM predictions, assuming SM production cross sections; from the ATLAS combination~\cite{ATLASlegacy2026}.}
\label{fig:ATLASxsBR}
\vspace*{-2mm}
\end{figure}

\begin{figure}[!h]
\centering
\vspace*{-3mm}
\begin{minipage}[c]{0.49\textwidth}\centering\includegraphics[width=\textwidth]{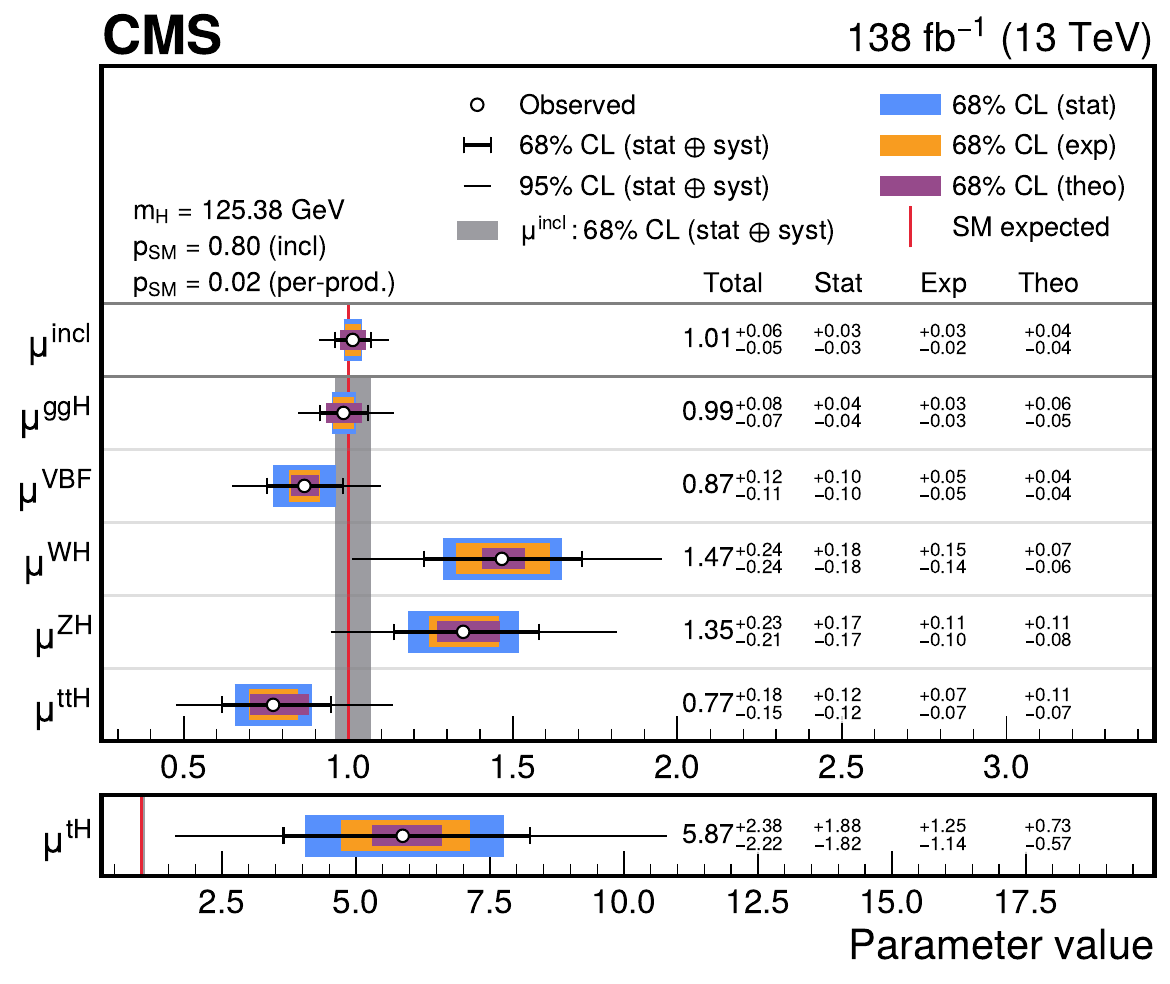}\end{minipage}\hfill
\begin{minipage}[c]{0.49\textwidth}\centering\includegraphics[width=\textwidth]{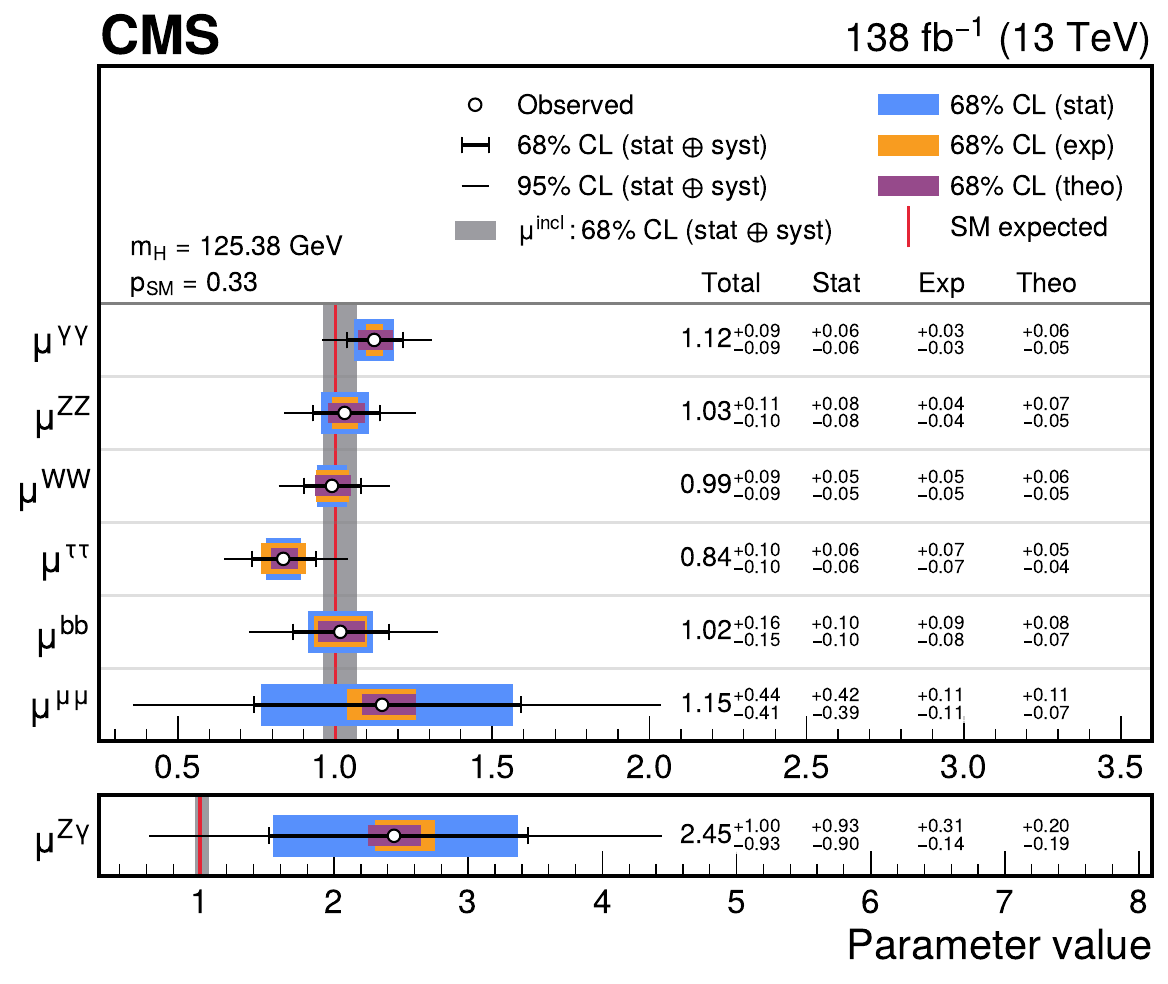}\end{minipage}
\vspace*{-3mm}
\caption{The inclusive and per production process signal strengths (left) and the per decay channel signal strengths (right) measured by CMS; the thick (thin) lines indicate the 68\% (95\%) CL intervals, and the colored bands the theoretical, experimental and statistical components of the uncertainty~\cite{CMScomb2026}.}
\label{fig:CMSmu}
\vspace*{-4mm}
\end{figure}

The production cross sections measured assuming SM branching ratios and the branching ratios measured assuming SM cross sections are shown in Fig.~\ref{fig:ATLASxsBR} for ATLAS, and the signal strengths per production process and per decay channel in Fig.~\ref{fig:CMSmu} for CMS. All main production modes, gluon fusion, VBF, $WH$, $ZH$ and $t\bar tH$, are observed with significances well above five standard deviations, as are the decays into $\gamma\gamma$, $ZZ^*$, $WW^*$, $\tau\tau$ and $b\bar b$. The cross sections for gluon fusion and VBF are measured with a precision of about 7 and 10\%, respectively, and the uncertainties on the $WH$ and $ZH$ cross sections have been reduced by about 30\% compared to the previous combination~\cite{ATLASlegacy2026}. A summary is as follows: 

-- The ATLAS results are in overall agreement with the SM, with $p$--values of 20\% for the production modes, where the cross section for the $t\bar tH$ production process shows a mild deficit, and 85\% for the decays~\cite{ATLASlegacy2026}. 

-- In the CMS combination, the decay channels are compatible with the SM ($p=0.33$), while the production modes show a small tension ($p=0.02$), driven by an excess of 2.2 standard deviations in single top associated production $tH$ and by $WH$ and $ZH$ rates about two standard deviations above the SM~\cite{CMScomb2026}. 

-- The rare decays $H\to\mu\mu$ and $H\to Z\gamma$ are now measured with precisions of order 30--40\%, and the decay $H\to c\bar c$ is constrained to a few times the SM value. 

-- Finally, the 32 (31) products $\sigma_i\times{\rm BR}_f$ measured by ATLAS (CMS) are all compatible with the SM, with a global $p$--value of 53\% for ATLAS.

\begin{figure}[!h]
\vspace*{-5mm}
\centering
\begin{minipage}[c]{0.48\textwidth}\centering\includegraphics[width=\textwidth]{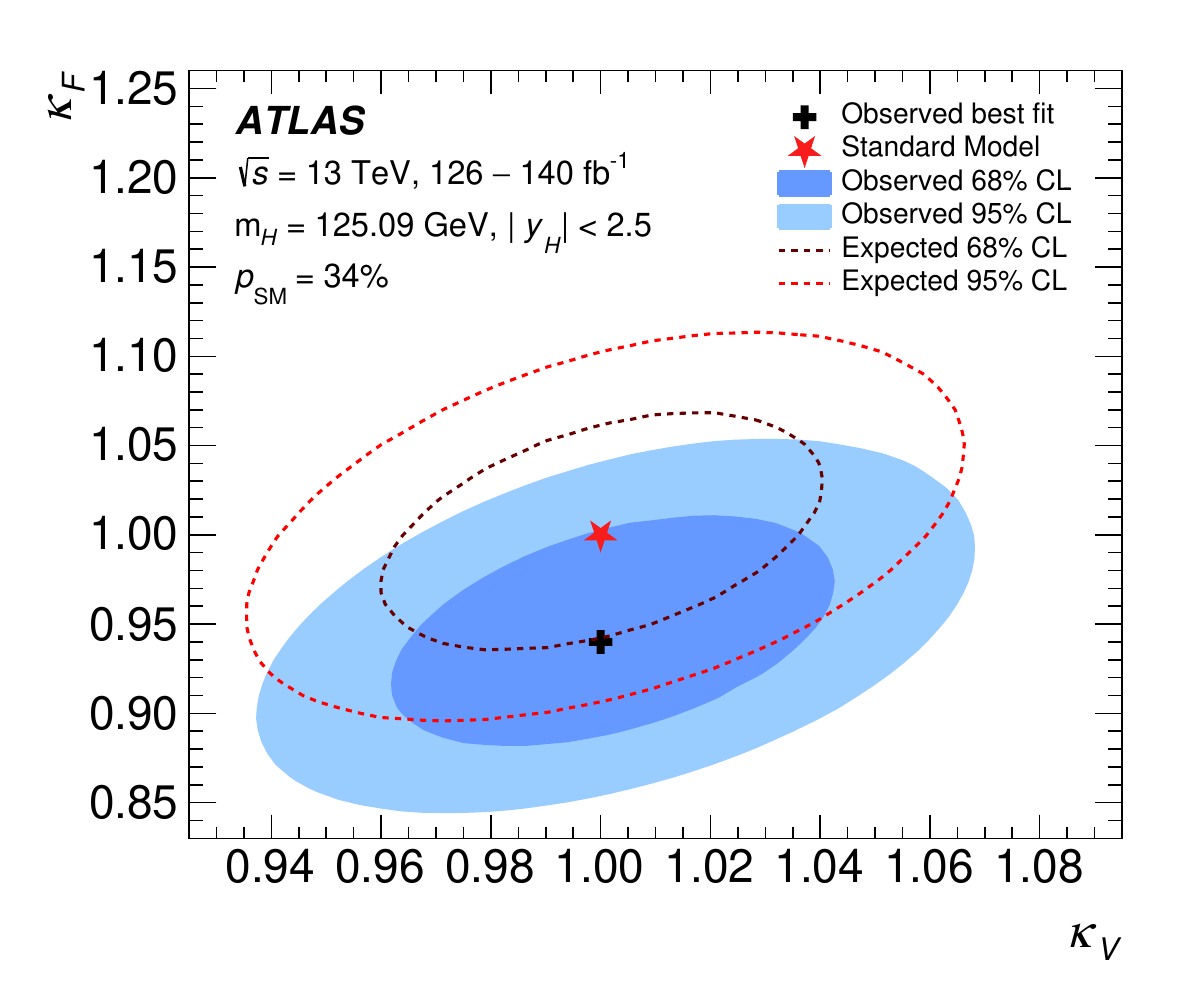}\end{minipage}\hfill
\begin{minipage}[c]{0.495\textwidth}\centering\includegraphics[width=\textwidth]{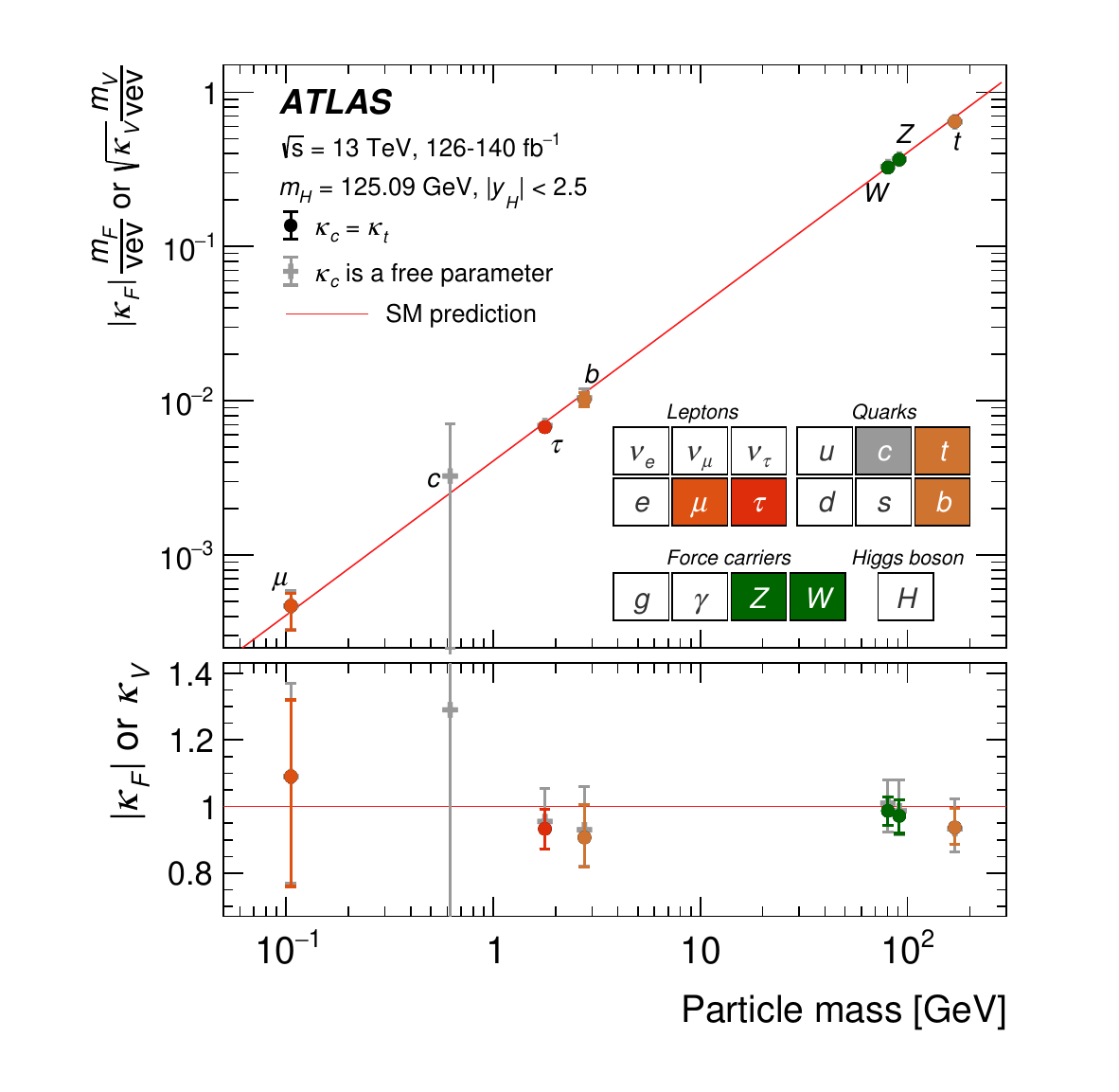}\end{minipage}
\vspace*{-5mm}
\caption{Left: the 68\% and 95\%CL contours in the $(\kappa_V,\kappa_F)$ plane. Right: the coupling modifiers as a function of the particle masses, shown as $|\kappa_F|m_F/v$ for fermions and $\sqrt{\kappa_V}m_V/v$ for gauge bosons; the dashed line is the SM prediction. From the ATLAS combination~\cite{ATLASlegacy2026}.}
\label{fig:ATLASkappaV}
\vspace*{-.1mm}
\end{figure}

The simplest fit assumes a universal modifier $\kappa_V$ for the couplings to the $W$ and $Z$ bosons and $\kappa_F$ for those to all fermions, the loop--induced couplings being resolved in terms of these two parameters. ATLAS obtains~\cite{ATLASlegacy2026}
\beq
\kappa_V=1.002^{+0.027}_{-0.026}\, ,\qquad \kappa_F=0.945^{+0.043}_{-0.041}\, ,
\label{eq:kVkF}
\eeq
i.e.\ a determination of the couplings to vector bosons at the 3\% level and to fermions at the 4\% level, as shown in the left panel of Fig.~\ref{fig:ATLASkappaV}. The sign degeneracy $(\kappa_V,\kappa_F)\to(-\kappa_V,-\kappa_F)$ cannot be lifted, but the relative sign of the couplings is fixed by the interference in $H\! \to\! \gamma\gamma$ and $tH$ production, and the solution with $\kappa_V\kappa_F<0$ is excluded with high significance. The Higgs coupling to the weak gauge bosons, which is the hallmark of the Higgs mechanism, is thus established with a remarkable precision, as is its universal coupling to fermions.

\begin{figure}[!h]
\vspace*{-.2mm}
\centering
\begin{minipage}[c]{0.33\textwidth}\centering\includegraphics[width=\textwidth]{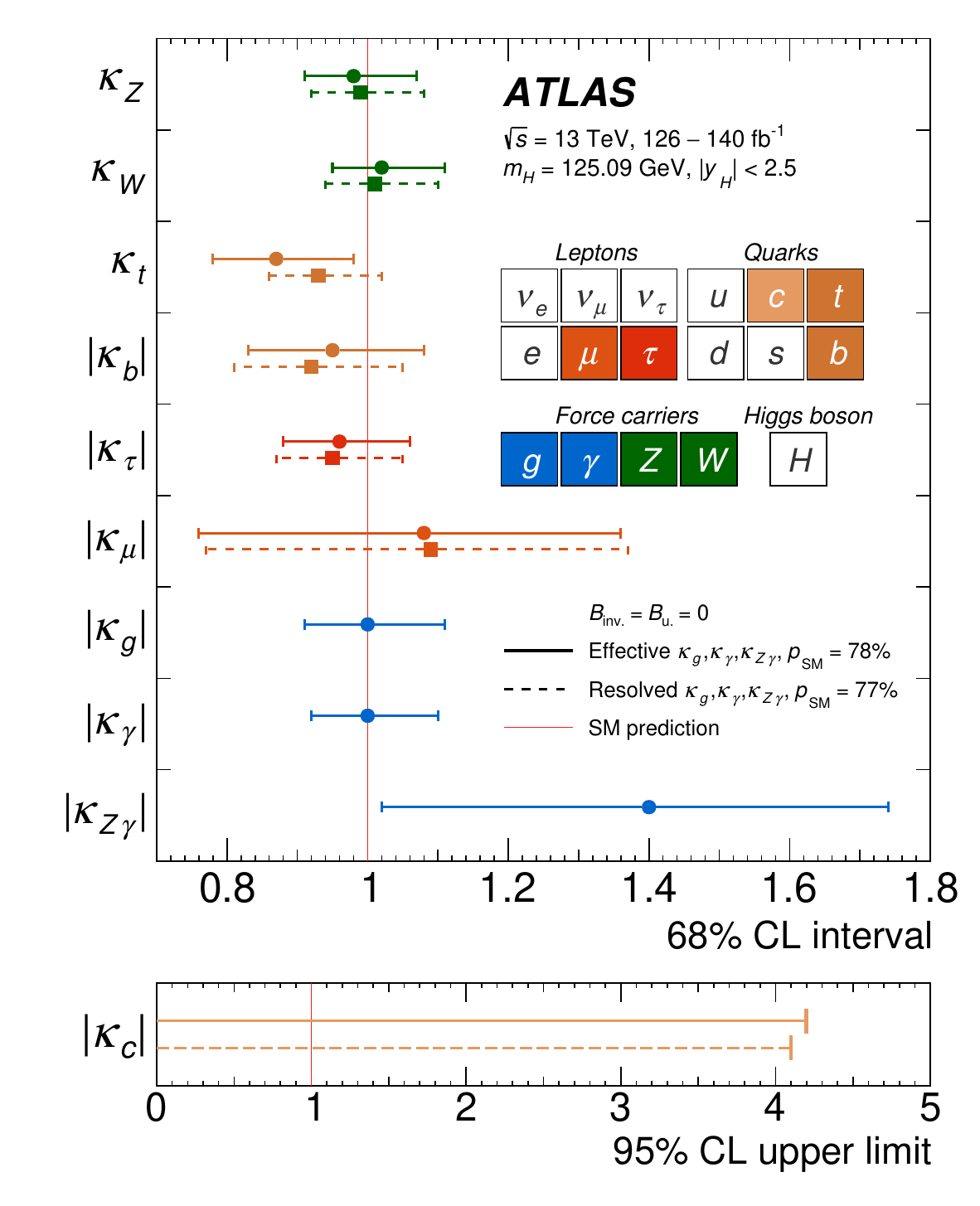}\end{minipage}\hfill
\begin{minipage}[c]{0.33\textwidth}\centering\includegraphics[width=\textwidth]{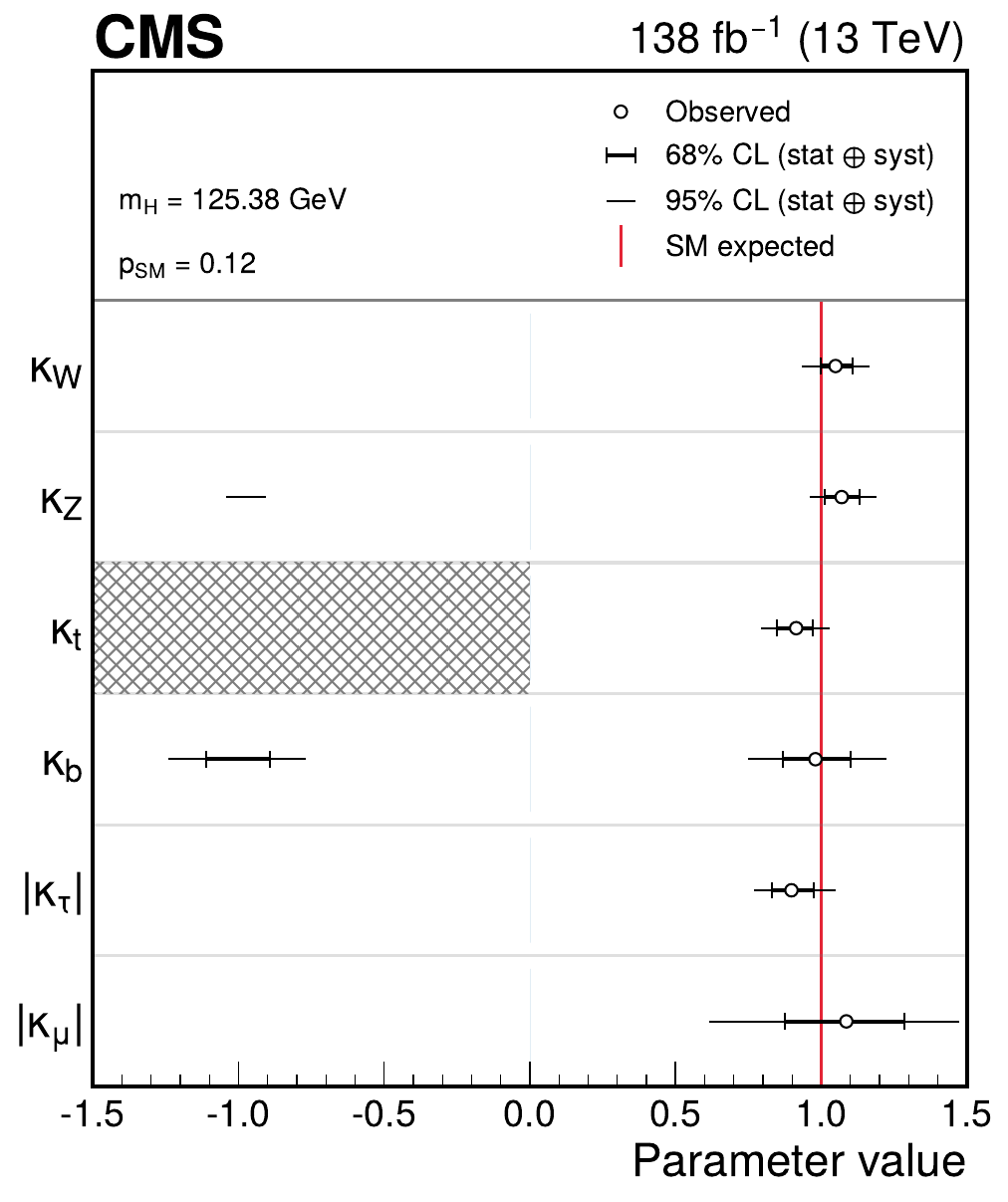}\end{minipage}\hfill
\begin{minipage}[c]{0.33\textwidth}\centering\includegraphics[width=\textwidth]{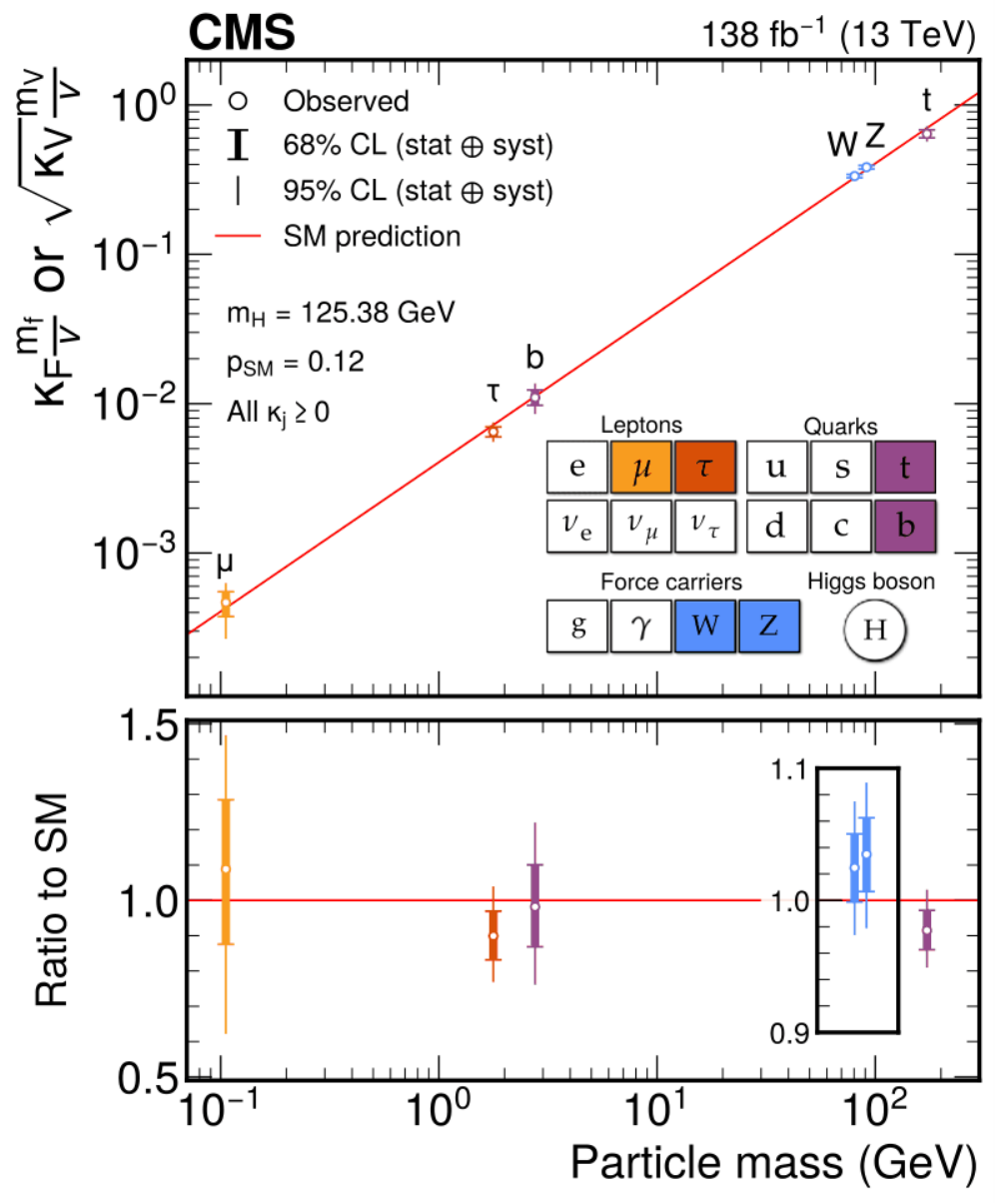}\end{minipage}
\vspace*{-2mm}
\caption{The coupling modifiers of the Higgs boson to fermions and gauge bosons measured by ATLAS with $\kappa_c$ free and no beyond the SM contributions to the decays
(left)~\cite{ATLASlegacy2026}, and by CMS in the resolved parameterization, together with the corresponding reduced couplings as a function of the particle masses (center and right)~\cite{CMScomb2026}.}
\label{fig:CMSkappa}
\vspace*{-4mm}
\end{figure}

In the most general fits, each coupling has its own modifier: $\kappa_W$, $\kappa_Z$, $\kappa_t$, $\kappa_b$, $\kappa_c$, $\kappa_\tau$, $\kappa_\mu$ and, in the effective parameterization, $\kappa_g$, $\kappa_\gamma$ and $\kappa_{Z\gamma}$. The results of ATLAS and CMS are shown in Figs.~\ref{fig:ATLASkappaV} and \ref{fig:CMSkappa}. Assuming no new decay channels, the couplings to the $W$ and $Z$ bosons and to the top quark are determined with a precision of 5--7\%, those to the $b$ quark and to the $\tau$ lepton with a precision of 6--8\%, and the coupling to the muon, the first measurement of a coupling to a second generation fermion, with a precision of about 25--30\%~\cite{ATLASlegacy2026,CMScomb2026}. The coupling to the charm quark is only weakly constrained, $|\kappa_c|\lsim2.3$ at 95\% CL for ATLAS, but the measurements already exclude that it is as strongly as the one of the bottom quark. All coupling modifiers are compatible with the SM, with a $p$--value of 77\% for ATLAS. The most striking illustration of these results is shown in the right panel of Fig.~\ref{fig:ATLASkappaV} and in Fig.~\ref{fig:CMSkappa}: when the reduced couplings $\kappa_f\,m_f/v$ for fermions and $\sqrt{\kappa_V}\,M_V/v$ for gauge bosons are plotted as a function of the particle masses, they lie on a single straight line spanning three orders of magnitude, from the muon to the top quark, exactly as predicted by the SM. This is the most direct evidence that the Higgs boson is at the origin of the masses of the elementary particles. A few aspects are worth discussing.

\underline{Ratios of couplings.} The extraction of absolute couplings from the signal strengths requires an assumption on the total width, since only the combinations $\kappa_i^2\kappa_f^2/\kappa_H^2$ are measured. Ratios of couplings, on the other hand, can be determined without any assumption. It was proposed in Ref.~\cite{Djouadi:2012rh} to consider ratios of production cross sections times branching ratios, $\sigma_i{\rm BR}_f/\sigma_{i'}{\rm BR}_{f'}$, in which not only the total width cancels, but also most of the theoretical uncertainties on the production cross sections, which are of order 10\% for gluon fusion, and some experimental systematic uncertainties such as the one on the luminosity. For instance, the ratio $\sigma(gg \! \to \! H\to\! \gamma\gamma)/\sigma(gg\! \to \! H\! \to \! ZZ^*)$ measures $\kappa_\gamma^2/\kappa_Z^2$ independently of the gluon--fusion cross section and of its large uncertainties, and $\sigma(t\bar tH)\,{\rm BR}(\gamma\gamma)/\sigma(gg\to H)\,{\rm BR}(\gamma\gamma)$ measures $\kappa_t^2/\kappa_g^2$; the couplings can then be probed with an accuracy that is limited mainly by the statistics, reaching the percent level for some ratios at the end of the LHC program. The experiments now present such model--independent fits in terms of ratios $\lambda_{ij}\!=\!\kappa_i/\kappa_j$ and of a reference product, for instance $\kappa_{gZ}\!=\! \kappa_g\kappa_Z/\kappa_H$~\cite{ATLASlegacy2026,CMScomb2026}; the ATLAS results for eight such ratios are compatible with the SM, with precisions ranging from 5\% for $\lambda_{WZ}$ to 30\% for the ratios involving the rare decays~\cite{ATLASlegacy2026}.

\underline{The running of the $b$--quark mass.} A beautiful illustration of the precision reached is the first determination of the $\overline{\rm MS}$ $b$--quark mass at the scale $\mH$ from the Higgs couplings~\cite{ATLASlegacy2026}. As discussed in \S\ref{sec:1.1}, the $H\to b\bar b$ partial width is proportional to $\bar m_b^2(\mH)\approx(2.8~{\rm GeV})^2$, and the ratio $\Gamma_{bb}/\Gamma_{ZZ}$, extracted from the combination of all channels, can be translated into a value of $\bar m_b(\mH)$; evolving it down with the renormalization group, ATLAS obtains $\bar m_b(\bar m_b)=4.18\pm0.02$ GeV, in agreement with the low--energy determinations of Table~\ref{tab:SMinputs}. Characterizing the running between $\bar m_b$ and $\mH$ by a parameter $x$, equal to 1 in the SM and to 0 if the mass did not run, one finds $x=1.04\pm0.12\,({\rm exp})\pm0.05\,(\alpha_s)$; the no--running hypothesis is excluded by more than eight standard deviations. The Higgs boson thus confirms, at the highest scale probed so far, the QCD running of the quark masses that was essential to obtain the correct $H\to b\bar b$ rate in \S\ref{sec:1.1}.

\underline{The couplings to the light fermions.} Apart from the muon, the couplings to the fermions of the first two generations are a much harder target~\cite{Delaunay:2013pja,Perez:2015aoa}. For the charm quark, the direct searches for $H\to c\bar c$ rely on the $VH$ and $t\bar tH$ production modes and on charm--tagging algorithms based on machine learning, validated with the observation of $VZ$ production with $Z\to c\bar c$~\cite{CMS:2022psv}; with the full Run~II data, they give $|\kappa_c|<4.2$ for ATLAS~\cite{ATLASVHcc2025} and $|\kappa_c|<3.5$ for CMS~\cite{CMSHcc2026} at 95\% CL. They are complemented by indirect constraints from the $p_T^H$ distribution, which is sensitive to the light--quark loops and to the $c\bar c\to H$ contributions~\cite{Bishara:2016jga,Soreq:2016rae,ATLASdiff2023,CMSdiff2026}, from the production in association with a charm quark~\cite{CMScH2025,CMScHWW2026}, and from the exclusive decays $H\to J/\psi\,\gamma$~\cite{Bodwin:2013gca,Kagan:2014ila,Konig:2015qat}, whose branching ratio is bounded at the level of a few times $10^{-4}$, two orders of magnitude above the SM prediction~\cite{ATLASJpsi2023,CMSJpsi2025}. The coupling to the strange quark, which enters the $H\to s\bar s$ rate of Table~\ref{tab:BR}, and those to the $u,d$ quarks are probed in a similar way, through the decays $H\to\phi\gamma$, $\rho\gamma$, $\omega\gamma$ and $K^{*}\gamma$~\cite{ATLAS:2017gko,ATLASomega2023} and through $H\gamma$ production~\cite{Aguilar-Saavedra:2020rgo,CMSHgamma2025}, but the present bounds only exclude couplings as large as those of the third generation quarks. Finally, the searches for $H\to e^+e^-$ give ${\rm BR}<3.6\times10^{-4}$ (ATLAS) and $3.0\times10^{-4}$ (CMS)~\cite{ATLASHee2020,CMSHee2023}, almost five orders of magnitude above the SM value of $5\times10^{-9}$. The HL--LHC should reach $|\kappa_c|\lsim1.5$~\cite{ATLAS:2025HLLHC}, but the determination of the charm and strange Yukawa couplings is one of the main goals of the future Higgs factories~\cite{Duarte-Campderros:2018ouv,Liang:2023wpt}, as will be discussed in chapter~\ref{chap:4}.

\underline{Lepton flavor violating decays.} In the SM, the Higgs couplings are flavor diagonal, but flavor--violating Yukawa couplings can be generated in models with several Higgs doublets or by the operators ${\cal O}_{fH}$ of eq.~(\ref{eq:SMEFTops}), when they are not aligned with the fermion mass matrices~\cite{Blankenburg:2012ex,Harnik:2012pb}. In the quark sector, such couplings are strongly constrained by meson mixing, but in the lepton sector, the decays $H\to\mu\tau$ and $e\tau$ could have branching ratios of up to ten percent without conflicting with the bounds on $\tau\to\mu\gamma$ and $e\gamma$, while the bound on $\mu\to e\gamma$~\cite{Adam:2013mnn} limits ${\rm BR}(H\to e\mu)$ to the $10^{-8}$ level~\cite{Harnik:2012pb}. A $2.4\sigma$ excess in the $\mu\tau$ channel reported by CMS with the Run~I data~\cite{Khachatryan:2015kon} generated some excitement but was not confirmed. With the Run~II data, the 95\% CL limits are ${\rm BR}(H\to\mu\tau)<0.18\%$ and $0.15\%$, and ${\rm BR}(H\to e\tau)<0.20\%$ and $0.22\%$ for ATLAS and CMS, respectively~\cite{ATLASLFV2023,CMSLFV2021}, an order of magnitude stronger than the indirect bounds, and ${\rm BR}(H\to e\mu)<6.2\times10^{-5}$ and $4.4\times10^{-5}$~\cite{ATLASHee2020,CMSemu2023}; in the latter channel, CMS observed an excess with a global significance of $2.8\sigma$ for an additional resonance with a mass of about 146 GeV~\cite{CMSemu2023}.

\underline{Differential measurements and effective field theory.} Beyond the inclusive rates, the experiments measure the cross sections in kinematical bins defined by the simplified template cross section (STXS) framework~\cite{YR4}, and differential and fiducial cross sections in the cleanest channels; for instance, ATLAS has measured the $H\to ZZ^*\to4\ell$ fiducial cross section with the first 164 fb$^{-1}$ of Run~III data at 13.6 TeV, $\sigma_{\rm fid}=3.65^{+0.35}_{-0.33}$ fb, in agreement with the SM prediction of 3.68 fb~\cite{ATLAS4lRun3}. These measurements, which are sensitive to the momentum dependence of the Higgs couplings, are interpreted within the SM effective field theory, in which new physics at a scale $\Lambda$ above the electroweak scale is described by dimension--six operators built from the SM fields. Both collaborations present global fits of the Wilson coefficients of these operators, which are found to be compatible with zero~\cite{ATLASlegacy2026,CMScomb2026}; this framework, which goes beyond the scope of the present discussion, provides the natural language to combine the Higgs measurements with the electroweak, top and flavor data.\vspace*{-2mm}


\subsubsection{The total width and invisible Higgs decays}\vspace*{-2mm}
\label{sec:1.3.2}

\underline{The total Higgs width from the off--shell interference.} 

A direct measurement of the total width would have been possible for a heavy Higgs boson: above $\mH\approx180$ GeV, $\Gamma_H$ exceeds 1 GeV and, for $\mH\gsim500$ GeV, it becomes so large, $\Gamma_H\gsim100$ GeV, as a result of the decays into longitudinal gauge bosons, $\Gamma(H\to VV)\propto\mH^3$, that it could be measured from the line shape. In contrast, the width of the 125 GeV Higgs boson is far too small to be resolved experimentally. It was however noticed~\cite{KauerPassarino,CaolaMelnikov,Campbell:2013una} that, in the processes $pp\to VV\to4f$ with $V=W,Z$, a large fraction of the Higgs--mediated cross section lies in the off--shell region where the invariant mass of the $VV$ system is larger than $2M_V$; at $\sqrt s=8$ TeV, for instance, about 15\% of the $gg\to H\to ZZ^*$ cross section has $M_{ZZ}\gsim140$ GeV. As the Breit--Wigner Higgs propagator is $1/[(M_{ZZ}^2-\mH^2)^2+\mH^2\Gamma_H^2]$, the cross section for gluon fusion reads
\bea
\frac{{\rm d}\sigma_{gg\to H\to ZZ}}{{\rm d}M_{ZZ}^2}\propto\frac{g_{ggH}^2\,g_{HZZ}^2}{(M_{ZZ}^2-\mH^2)^2+\mH^2\Gamma_H^2}\, ,
\label{eq:offshellBW}
\eea
and, integrating it either in a small region around the resonance or above the threshold $M_{ZZ}>2M_Z$, one obtains the on--shell and off--shell cross sections
\bea
\sigma^{\rm on-shell}_{gg\to H\to ZZ}\propto {g_{ggH}^2\,g_{HZZ}^2}/( {\mH\,\Gamma_H})\, ,\qquad
\sigma^{\rm off-shell}_{gg\to H\to ZZ}\propto {g_{ggH}^2\,g_{HZZ}^2}/({4M_Z^2})\, .
\label{eq:offshell}
\eea
The on--shell cross section is unchanged under a common scaling of the squared couplings and of the total width, while the off--shell one increases linearly with this factor: the measurement of the two observables thus determines $\Gamma_H$, provided that the couplings are the same on and off the mass shell. Besides the dominant $q\bar q\to ZZ$ background, there is a gluon--initiated continuum $gg\to ZZ$, generated by quark box diagrams, which interferes destructively with the off--shell signal; this interference, which is due to the two thresholds at $2M_Z$ in the $H\to ZZ$ decay and at $2m_t$ in the $gg\to H$ production and which plays a crucial role in the unitarity of the SM amplitudes, must be modeled precisely, including the NLO QCD corrections to the $gg\to ZZ$ continuum.

\begin{figure}[!h]
\vspace*{-2mm}
\centerline{
\hspace*{-3mm}
\begin{minipage}[c]{0.52\textwidth}\centering\includegraphics[width=\textwidth]{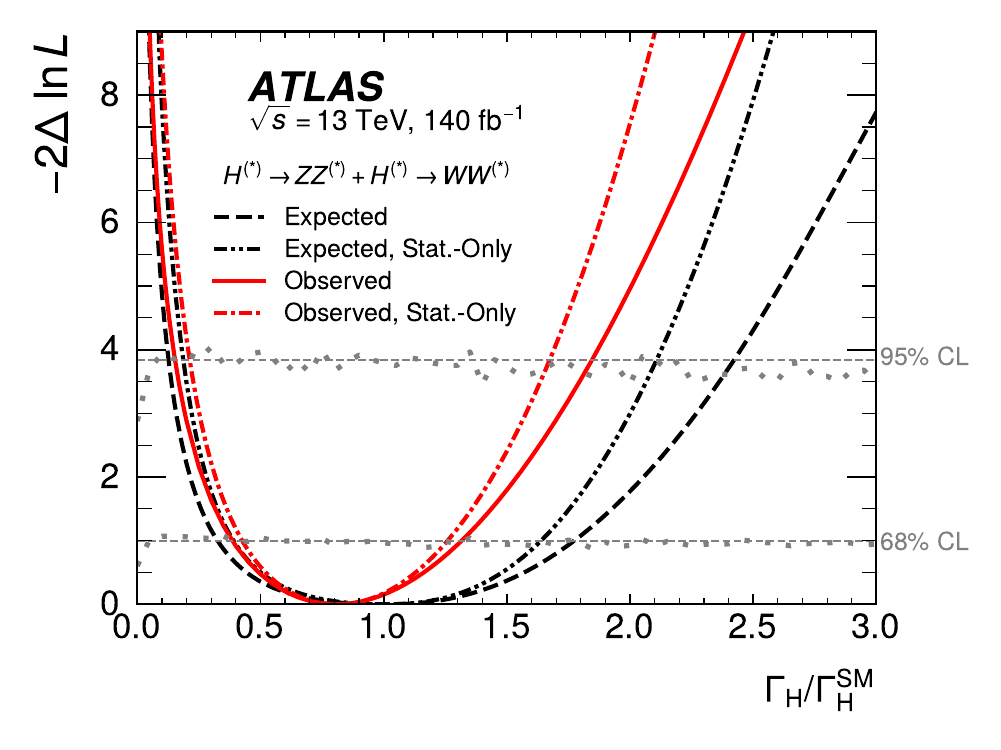}\end{minipage}\hspace*{-4mm}
\begin{minipage}[c]{0.52\textwidth}\centering\includegraphics[width=\textwidth]{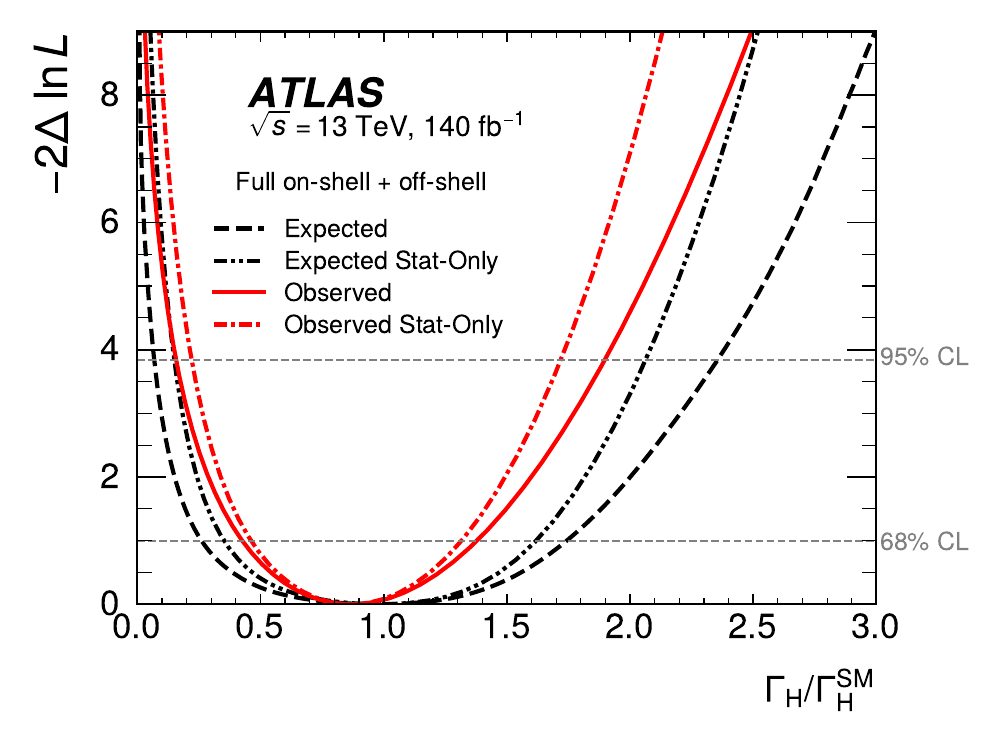}\end{minipage}
}
\vspace*{-3mm}
\caption{Observed and expected negative log--likelihood scans as a function of the ratio $\Gamma_H/\Gamma_H^{\rm SM}$ of the total Higgs width to its SM prediction, from the combination of the on--shell and off--shell $ZZ$ and $WW$ channels in the ATLAS latest combination~\cite{ATLASlegacy2026}.}
\label{fig:width}
\vspace*{-2mm}
\end{figure}

The first measurements gave $\Gamma_H<13$ MeV at 95\% CL with the Run~I data of CMS and $\Gamma_H<14.4$ MeV with 36 fb$^{-1}$ of ATLAS data at 13 TeV, and CMS obtained $\Gamma_H=3.2^{+2.8}_{-2.2}$ MeV by combining the $H\to ZZ^*\to4\ell$ channel with all production modes using the Run~I data and 77.5 fb$^{-1}$ of Run~II data, a remarkably precise result at the time~\cite{DMreview}. With the full Run~II data, both experiments have obtained evidence for off--shell Higgs production: CMS measured $\Gamma_H=3.2^{+2.4}_{-1.7}$ MeV from the $ZZ\to4\ell$ and $2\ell2\nu$ channels~\cite{offshellCMS}, and ATLAS $\Gamma_H=4.3^{+2.7}_{-1.9}$ MeV~\cite{offshellATLAS}. The ATLAS combination of the on--shell and off--shell $ZZ$ and $WW$ channels observes off--shell production with a significance of 3.7$\sigma$ and gives~\cite{ATLASlegacy2026}
\bea
\Gamma_H=3.6^{+2.1}_{-1.6}~{\rm MeV}\, ,
\label{eq:GammaHmeas}
\eea
in agreement with the SM value; the corresponding likelihood scans are shown in Fig.~\ref{fig:width}. One should, however, emphasize that the measurement is model dependent: it relies on the assumption that the off--shell Higgs couplings are the same as the on--shell ones, which is not the case in many scenarios with new physics, for instance with new particles in the $ggH$ loop or with momentum--dependent $HVV$ couplings. These bounds should thus be taken with care beyond the SM. A model--independent determination of the total width at the percent level will require a future $e^+e^-$ collider, as will be discussed later.

\underline{Indirect constraints from the signal strengths.} 

\begin{figure}[!h]
\vspace*{-.8cm}
\centering
\hspace*{-.5cm}
\begin{minipage}[c]{0.41\textwidth}\centering\includegraphics[width=\textwidth]{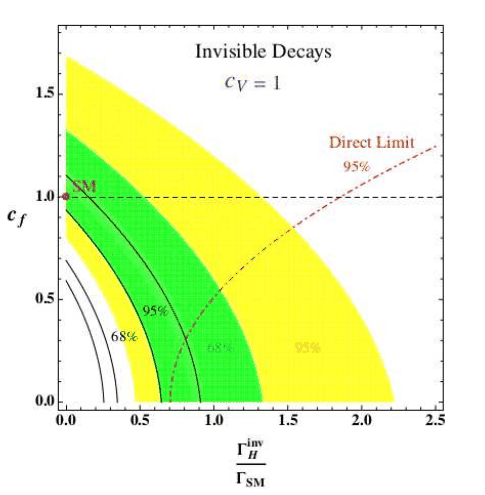}\end{minipage}
\begin{minipage}[c]{0.55\textwidth}\centering\includegraphics[width=\textwidth]{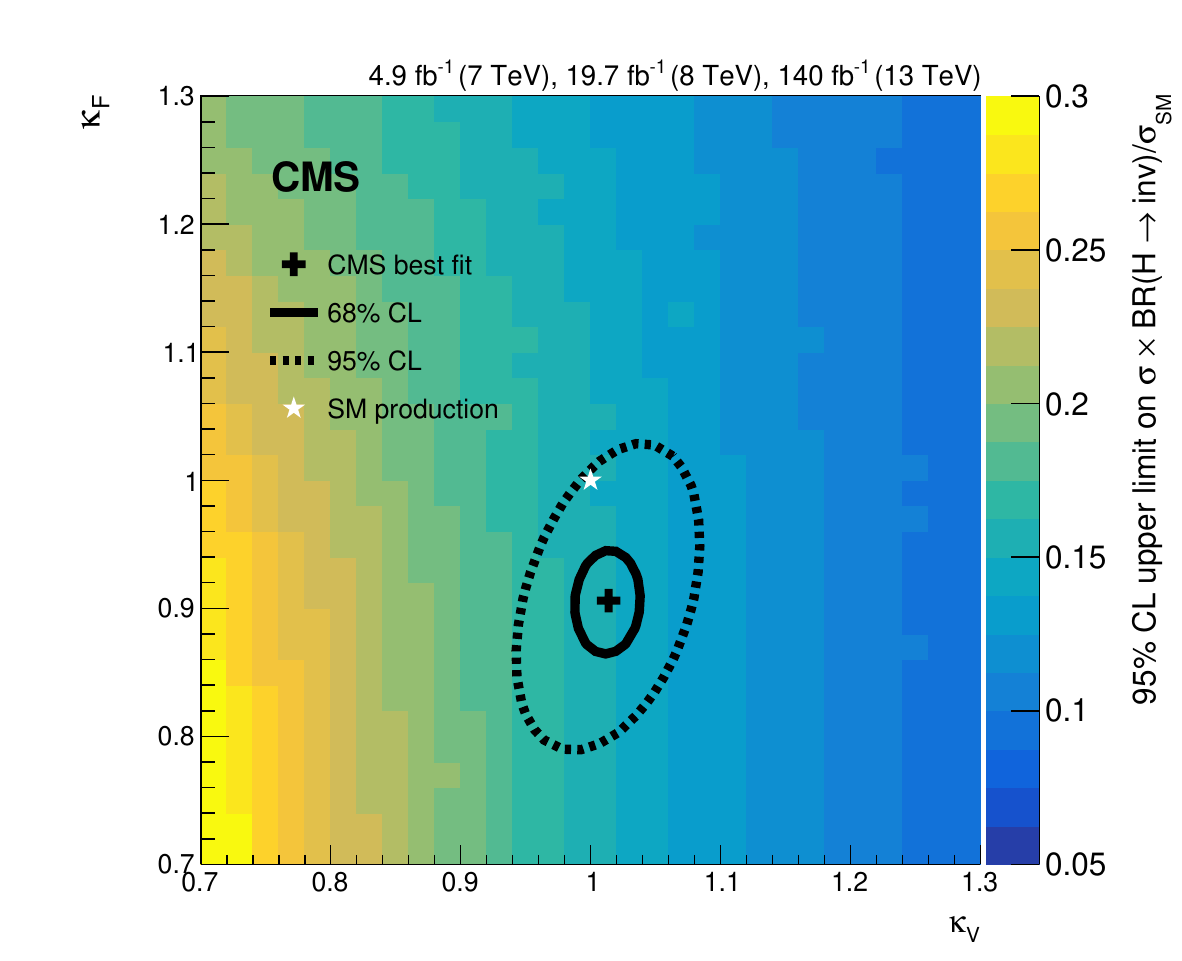}\end{minipage}
\vspace*{-.2cm}
\caption{Left: the 1$\sigma$ and 2$\sigma$ domains from $\mu_{ZZ}$ for $c_V\!=\!1$ in the plane $[c_f,\Gamma_{\rm inv}/\Gamma_H^{\rm SM}]$ with the Run~I data; the dependence on the theoretical uncertainties is shown by the black curves~\cite{Djouadi:2013qya}. Right: the observed 95\%CL upper limit on ${\rm BR}(H\!\to\!{\rm inv})$ from the CMS direct searches as a function of the coupling modifiers $\kappa_V$ and $\kappa_F$, with the best--fit values of $\kappa_V$ and $\kappa_F$ from the visible Higgs decays (black cross) and their 68\% and 95\%CL contours~\cite{CMSinv}.}
\label{fig:invindirect}
\vspace*{-.1cm}
\end{figure}

The invisible Higgs width can also be constrained indirectly through the fit of the Higgs couplings, in particular with the signal strength $\mu_{ZZ}$, which is one of the most accurate and theoretically cleanest ones: $\Gamma_{\rm inv}$ enters through the total width, $\mu_{ZZ}\propto\Gamma(H\to ZZ)/\Gamma_H$ with $\Gamma_H=\Gamma_{\rm inv}+\Gamma_H^{\rm SM}$, where $\Gamma_H^{\rm SM}$ is calculated with free coupling modifiers $c_f$ and $c_V$ for the couplings to fermions and gauge bosons. The resulting constraints in the plane $[c_f,\Gamma_{\rm inv}/\Gamma_H^{\rm SM}]$, obtained with the early Run~I data and for $c_V=1$, are shown in the left--hand side of Fig.~\ref{fig:invindirect}~\cite{Djouadi:2013qya}; assuming theoretical uncertainties on the production cross sections of about 30\%, they gave $\Gamma_{\rm inv}/\Gamma_H^{\rm SM}\lsim50\%$ at 95\% CL for $c_f=c_V=1$. With the full Run~I data, the ATLAS and CMS combination, in which all Higgs couplings were left free and an additional contribution $B_{\rm BSM}$ to the total width was allowed, gave $B_{\rm BSM}<0.34$ at 95\% CL~\cite{ATLAS:2016neq}.

The interplay between the invisible width and the Higgs couplings works in both directions: the limits on ${\rm BR}(H\to{\rm inv})$ from the direct searches to be discussed below assume SM production rates, and they become weaker or stronger if the Higgs couplings to gauge bosons and fermions are reduced or enhanced. This is illustrated in  Fig.~\ref{fig:invindirect} (right), where the CMS limit on ${\rm BR}(H\to{\rm inv})$ is shown as a function of the coupling modifiers $\kappa_V$ and $\kappa_F$, together with the region allowed by the measurements of the visible Higgs decays~\cite{CMSinv}. 

As discussed before, the indirect constraints need an additional assumption to lift the degeneracy between an increase of all couplings and an increase of the total width, either $\kappa_V\leq1$ or the measurement of $\Gamma_H$  from the off--shell production. In the latest combinations, which include both the visible channels and the direct searches, ATLAS obtains 
\bea
{\rm ATLAS}:~~~B_{\rm inv}<0.12 ~~ {\rm and} ~~  B_{\rm u}<0.18 ~~{\rm at ~95\%CL},
\eea
 for the invisible and undetected branching ratios with $\kappa_V\leq1$, and $B_{\rm u}<0.32$ when this constraint is replaced by the off--shell measurement~\cite{ATLASlegacy2026}; CMS obtains~\cite{CMScomb2026}.
\bea 
{\rm CMS}:~~B_{\rm inv}<0.13 ~~ {\rm and} ~~  B_{\rm u}<0.25 ~~{\rm at ~95\%CL}.
\eea

\underline{Direct searches for invisible Higgs decays.} 

\begin{figure}[!h]
\vspace*{-.1mm}
\centering
\includegraphics[width=0.95\textwidth]{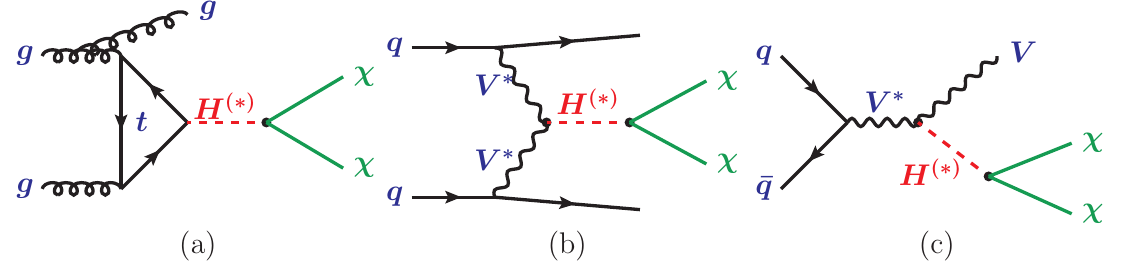}
\vspace*{-2mm}
\caption{Feynman diagrams for the production of a Higgs boson decaying into a pair of DM particles $\chi$: (a) gluon fusion with the emission of a jet, leading to a monojet signature, (b) vector boson fusion and (c) Higgs--strahlung. The Higgs is on--shell for  $m_\chi<\frac12\mH$.}
\label{fig:invdiagrams}
\vspace*{-3mm}
\end{figure}

A more direct and less model--dependent approach is to search for topologies with missing transverse energy that would signal the production of a Higgs decaying into invisible particles~\cite{DMreview,Djouadi:2011aa,Englert:2011yb,Choudhury:1993hv,Frederiksen:1994me,Gunion:1993jf,Eboli:2000ze,Kersevan:2002vu,Godbole:2003it,Davoudiasl:2004aj,Bai:2011wz,Djouadi:2012zc,Ghosh:2012ep}; the main production processes are shown in Fig.~\ref{fig:invdiagrams}. The most sensitive channel is VBF, $qq\to qqH$ with $H\to{\rm inv}$, in which the two forward tagging jets, with a large rapidity separation and invariant mass, provide a clean signature; a variant requires in addition the emission of a photon. The Higgs--strahlung processes $q\bar q\to ZH$ with $Z\to\ell^+\ell^-$ and, to a lesser extent, $q\bar q\to VH$ with hadronic $V$ decays, follow. In gluon fusion, the Higgs recoils against a hard jet emitted from the initial gluons or the top loop, $gg\to H+{\rm jet}$, leading to the monojet signature, which benefits from the large production rate but suffers from large backgrounds. Finally, the associated $t\bar tH$ production gives final states with top quarks and missing energy, which are analyzed by reinterpreting the searches for top squarks.

With the Run~I and early Run~II data, these searches excluded branching ratios of about 25\%~\cite{DMreview}. With the full Run~II data with about 139 fb$^{-1}$, the VBF channel alone excludes ${\rm BR}(H\to{\rm inv})>0.145$ at 95\% CL in ATLAS and $>0.18$ in CMS. In ATLAS, the $Z(\to\ell\ell)H$ channel gives a limit of 0.185, the monojet channel 0.329, the $t\bar tH$ channel 0.376 and the VBF+$\gamma$ channel 0.375~\cite{ATLASinv}. The combination of the Run~II analyses gives 0.113 (0.080), a 22\% improvement in sensitivity compared to the VBF channel alone, and the combination with the Run~I data gives the final ATLAS result~\cite{ATLASinv}
\bea
{\rm BR}(H\to{\rm inv})<0.107\ (0.077\ {\rm expected})\quad{\rm at~95\%~CL}\, ,
\label{eq:BRinvATLAS}
\eea
which would have been improved by about 50\% if all systematic uncertainties were ignored. 

\begin{figure}[!h]
\centering
\vspace*{-2mm}
\begin{minipage}[c]{0.5\textwidth}\centering\includegraphics[width=\textwidth]{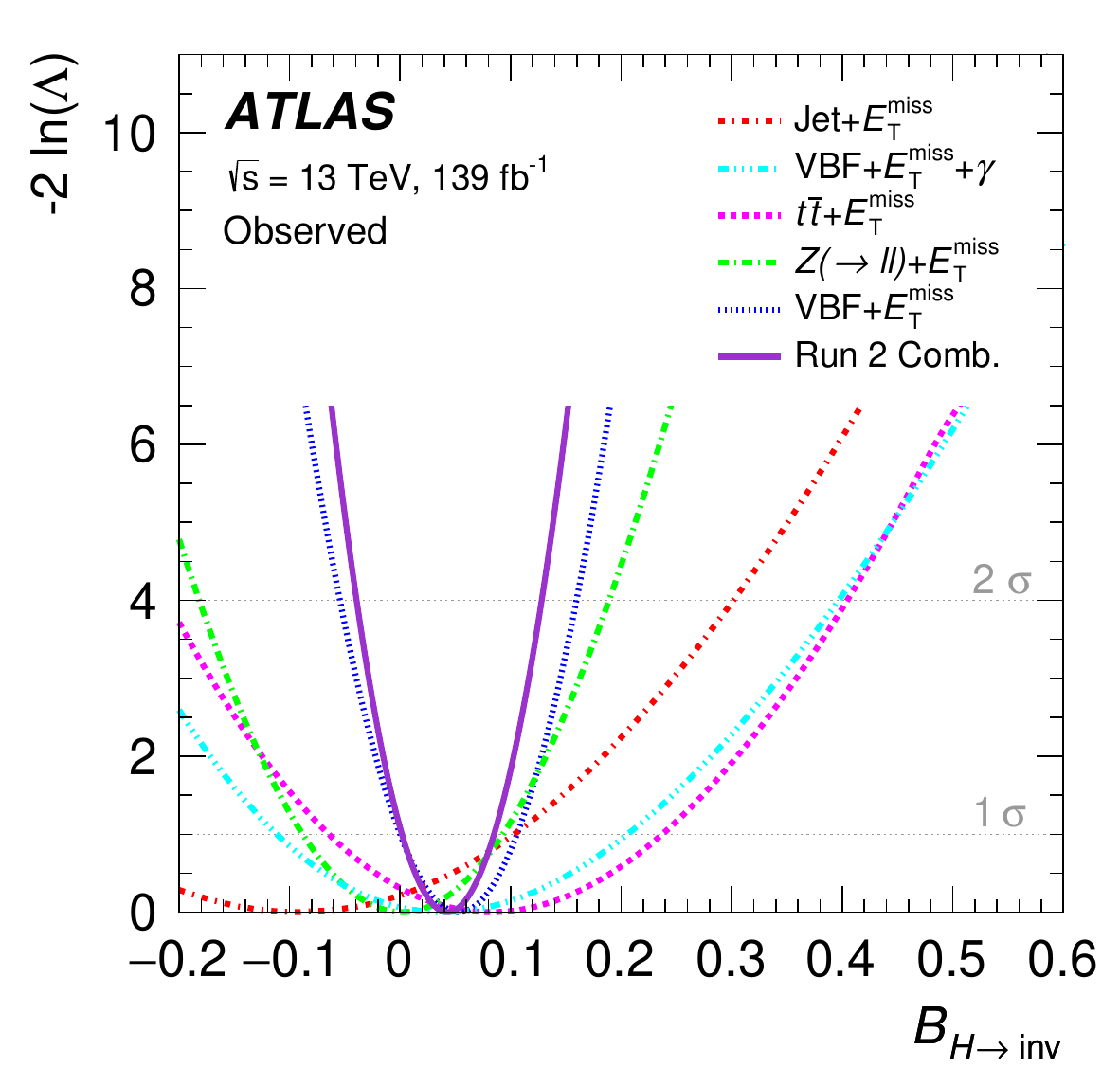}\end{minipage}\hspace*{-3mm}
\begin{minipage}[c]{0.53\textwidth}\centering\includegraphics[width=\textwidth]{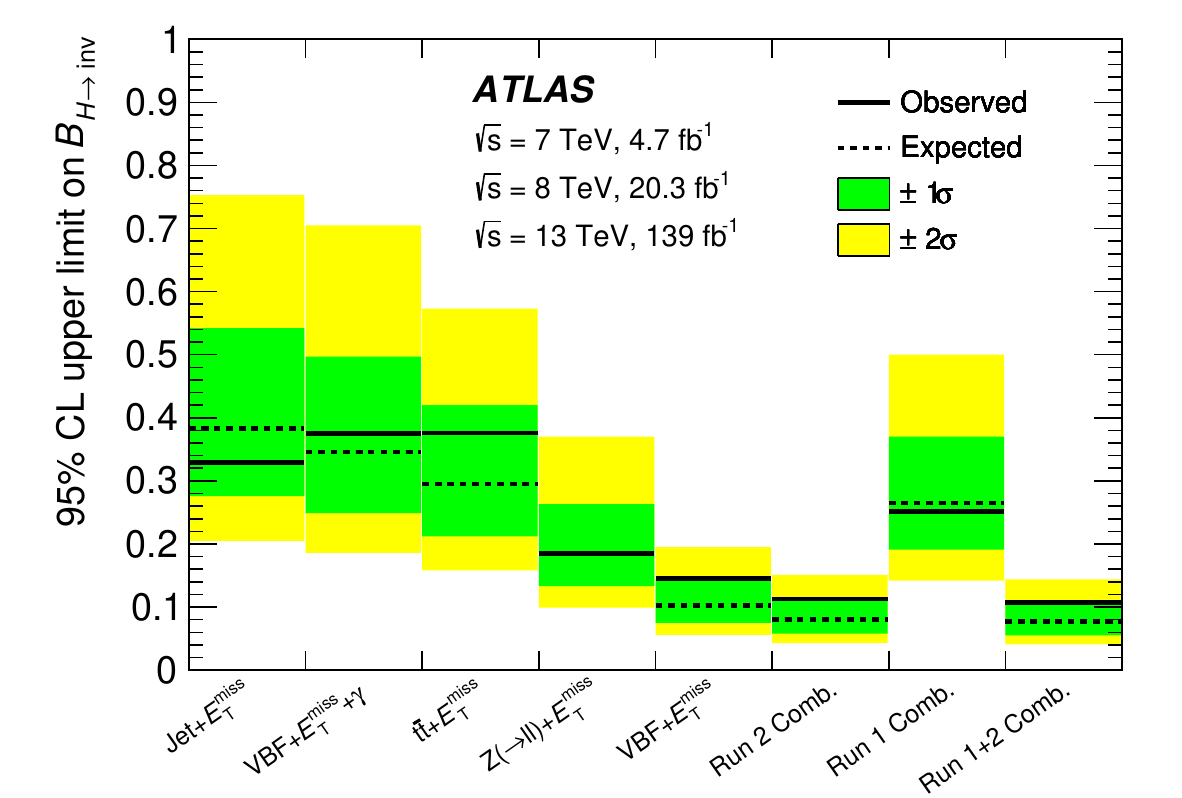}\end{minipage}
\vspace*{-1mm}
\caption{Left: the observed value of $-2\ln\Lambda$ as a function of ${\rm BR}(H\to{\rm inv})$ for the individual ATLAS Run~II analyses and their combination. Right: the observed and expected 95\% CL upper limits on ${\rm BR}(H\to{\rm inv})$ for the Run~II analyses targeting the monojet, VBF+$\gamma$, $t\bar tH$, $Z(\to\ell\ell)H$ and VBF final states, their combination, the Run~I combination and the full Run~I+2 result, with the $1\sigma$ and $2\sigma$ bands of the expected limit~\cite{ATLASinv}.}
\label{fig:invdirect}
\vspace*{-2mm}
\end{figure}

The likelihood scans of the individual Run~II analyses and of their combination, and the corresponding upper limits, are shown in Fig.~\ref{fig:invdirect}. CMS, which complemented its searches with a new analysis of the fully hadronic $t\bar tH$ and $VH$ final states, obtains ${\rm BR}(H\to{\rm inv})<0.16$ (0.09 expected) with the Run~II data and $<0.15$ (0.08 expected) in combination with the Run~I data, the best--fit value being $0.08\pm0.04$, compatible with the absence of a signal within two standard deviations~\cite{CMSinv}.

There are very interesting implications of the invisible Higgs decay searches and measurements discussed above. Indeed, the Higgs could be the portal to the dark matter (DM) in the universe, if the latter consists of weakly interacting massive particles (WIMPs) that interact with ordinary matter mainly through Higgs boson exchange~\cite{DMreview}. We will not discuss this very important issue here and leave it to chapter~\ref{chap:4} where at, end, we will review some aspects relating EWSB to cosmology and astroparticle physics. 

\clearpage
\subsubsection{The spin and CP properties of the Higgs boson}
\label{sec:1.3.3}\label{sec:CP}

~~~\underline{The spin of the Higgs boson} 

The observation of the decay $H\to\gamma\gamma$ immediately rules out the possibility that the new particle has spin one, thanks to the Landau--Yang theorem~\cite{Landau:1948kw,Yang:1950rg}, and the angular distributions in the $H\to ZZ^*\to4\ell$, $WW^*$ and $\gamma\gamma$ channels excluded all the spin--two hypotheses that were tested with the Run~I data~\cite{ATLASspin,CMSspin}. A spin--two particle is also very unlikely from a theoretical point of view and from the observed signal strengths~\cite{Djouadi:2013qya}. The observed Higgs boson is thus a spin--zero particle, and the question is whether it is a pure CP--even state, as predicted by the SM, or contains a CP--odd admixture, which would signal new sources of CP violation, a necessary ingredient of the baryon asymmetry of the universe.

\underline{Discriminating a CP--even from a CP--odd Higgs boson.} 

As discussed in detail in \S I.2, there are several simple ways to distinguish the SM CP--even Higgs boson, with $J^{PC}=0^{++}$, from a CP--odd state $A$ with $J^{PC}=0^{-+}$, which couples to gauge bosons only through loops, via the antisymmetric tensor $\epsilon_{\mu\nu\rho\sigma}$,
\beq
{\cal L}(HVV) \propto  H V_\mu V^{\mu} \, , \quad
{\cal L}(AVV) \propto  A V^{\mu\nu} \widetilde V_{\mu\nu} \, . 
\eeq 
A first one is the behavior of the decay $H\to ZZ^*$ near the kinematical threshold: as noted in \S\ref{sec:1.1}, the invariant mass spectrum of the off--shell $Z$ boson rises linearly with the velocity $\beta$ of the $Z$ bosons for a CP--even state, the decay proceeding through an S wave, while it rises like $\beta^3$ for a CP--odd state, the decay proceeding through a P wave
 \begin{eqnarray}
\frac{{\rm d} \Gamma (H \! \to \! VV^*)}{{\rm d}M_*^2} \! \propto \! \frac{\beta_V (M_H^4\beta_V^2  \!+ \!12M_V^2 M_*^2)}{(M_*^2\!-\!M_V^2)^2\!+\! M_V^2 \Gamma_V^2} \, , \ 
\frac{{\rm d} \Gamma (A \! \to \!  VV^*)}{{\rm d}M_*^2} \! \propto \!  \frac{M_*^2 \beta_V^3}{(M_*^2\!-\!M_V^2)^2 \!+ \! M_V^2 \Gamma_V^2} \, .~~ 
\end{eqnarray}
A second one is the distribution of the angle $\phi$ between the decay planes of the two $Z$ bosons in $H\to ZZ^{(*)}\to4\ell$, the analog of the method used to determine the parity of the neutral pion in $\pi^0\to e^+e^-e^+e^-$: for a pseudoscalar, the distribution is $1-\frac14\cos2\phi$ (up to small corrections from the lepton couplings), while for the SM Higgs boson the dependence on $\phi$ is weak, the coefficient of the $\cos\phi$ term being proportional to the small vector coupling of the leptons to the $Z$ boson and that of the $\cos2\phi$ term decreasing like $1/\gamma^4$ with the $Z$ boost $\gamma$, as the decay is dominated by longitudinal $Z$ bosons~\cite{DellAquila,Choi:2002jk,Tome1}. 
\begin{eqnarray}
\frac{{\rm d}\Gamma (H \rightarrow  VV)}{  {\rm d} \phi_3 }\sim 1+a_1 
c_{\phi_3} + a_2 c_{2\phi_3}
\, , \quad
\frac{{\rm d}\Gamma (A \rightarrow  VV)}{  {\rm d} \phi_3 }\propto 1 -
\frac{1}{4} c_{2\phi_3} \, . 
\end{eqnarray}
The polar angle distribution of the leptons is also different, $\sin^2\theta$ for the longitudinal $Z$ bosons produced by a CP-even and $1\!+\!\cos^2\theta$ for the transverse ones produced by a CP--odd. 

A third discriminant is the azimuthal angle $\Delta\phi_{jj}$ between the two forward tagging jets in vector boson fusion: for a CP--odd coupling, the distribution vanishes like $\sin^2\Delta\phi_{jj}$ for jets back--to--back or aligned in the transverse plane, while it is rather flat for the SM coupling~\cite{Plehn:2001nj,Hagiwara:2009wt,Djouadi:2013yb}. In associated $t\bar tH$ production and in the decays $H\to\tau^+\tau^-$, the CP properties of the Yukawa couplings are imprinted in the spin correlations of the fermions.

All these possibilities were discussed in  \S I.2, where we also highlighted  the shortcomings of each option. However, since then the discrimination between CP-even and CP-odd states became much more sophisticated as we will briefly summarize below.  

\underline{Anomalous couplings to gauge bosons and fermions.} 

The most general Lorentz--invariant amplitude for the decay of a spin--zero particle into two gauge bosons, which was discussed in Tome~I~\cite{Tome1}, can be written as
\beq
A(HVV)=\frac{1}{v}\left[a_1\,M_V^2\,\epsilon_1^*\!\cdot\epsilon_2^*+a_2\,f^{*(1)}_{\mu\nu}f^{*(2),\mu\nu}+a_3\,f^{*(1)}_{\mu\nu}\tilde f^{*(2),\mu\nu}\right],
\label{eq:HVVamp}
\eeq
where $\epsilon_i$ are the polarization vectors of the gauge bosons, $f^{(i)}_{\mu\nu}=\epsilon_\mu^{(i)}q_\nu^{(i)}-\epsilon_\nu^{(i)}q_\mu^{(i)}$ their field strengths and $\tilde f_{\mu\nu}=\frac12\epsilon_{\mu\nu\rho\sigma}f^{\rho\sigma}$ the dual field strengths. In the SM, $a_1=2$ for $V=Z$ (the tree--level coupling) and $a_2,a_3$ are generated only at the loop level. The term $a_2$ describes CP--even anomalous couplings, and the term $a_3$ a CP--odd coupling; in terms of an effective Lagrangian, the latter corresponds to an interaction $\tilde c_{HZZ}\,H Z_{\mu\nu}\tilde Z^{\mu\nu}$ (and similarly for the $W$ bosons and photons), while $a_2$ corresponds to $c_{HZZ}\,HZ_{\mu\nu}Z^{\mu\nu}$. A pure CP--odd state would have $a_1=a_2=0$. The experiments measure the effective cross--section fractions
\beq
f_{a3}=\frac{|a_3|^2\sigma_3}{|a_1|^2\sigma_1+|a_2|^2\sigma_2+|a_3|^2\sigma_3}\, ,
\label{eq:fa3}
\eeq
where $\sigma_i$ is the cross section of the process with $a_i=1$ and the other couplings set to zero, together with the relative phase of $a_3$; $f_{a3}=0$ in the SM and $f_{a3}=1$ for a pure CP--odd state. In the SM effective field theory with the Warsaw basis, the CP--odd $HZZ$ coupling is a combination of the Wilson coefficients of the operators $\tilde{\cal O}_{HW}=H^\dagger H\,\tilde W^a_{\mu\nu}W^{a,\mu\nu}$, $\tilde{\cal O}_{HB}$ and $\tilde{\cal O}_{HWB}$, $\tilde c_{HZZ}\propto(v^2/\Lambda^2)(c_W^2\,c_{H\tilde W}+s_W^2\,c_{H\tilde B}+s_Wc_W\,c_{H\tilde WB})$.

In the SMEFT, the CP--odd interactions are generated by the dimension--six operators obtained by replacing a field strength by its dual, $\tilde X_{\mu\nu}=\frac12\epsilon_{\mu\nu\rho\sigma}X^{\rho\sigma}$:
\beq
{\cal O}_{H\tilde G}=\Phi^\dagger\Phi \tilde G^a_{\mu\nu}G^{a\mu\nu}\, ,\ {\cal O}_{H\tilde W}=\Phi^\dagger\Phi \tilde W^a_{\mu\nu}W^{a\mu\nu}\, ,\ {\cal O}_{H\tilde B}=\Phi^\dagger\Phi \tilde B_{\mu\nu}B^{\mu\nu}\, ,\ {\cal O}_{H\tilde WB}=\Phi^\dagger\tau^a\Phi\tilde W^a_{\mu\nu}B^{\mu\nu}\, ,~~
\label{eq:CPoddops}
\eeq
which generate, after electroweak symmetry breaking, the CP--odd couplings $HG\tilde G$, $HZ\tilde Z$, $HZ\tilde F$, $HF\tilde F$ and $HW\tilde W$, i.e.\ the $a_3$ terms of eq.~(\ref{eq:HVVamp}); for instance, the $HZ\tilde Z$ coupling is proportional to the combination $c_W^2\,c_{H\tilde W}+s_W^2\,c_{H\tilde B}+s_Wc_W\,c_{H\tilde WB}$~\cite{Warsaw}. 

 For the fermions, the CP--odd Yukawa couplings arise from the imaginary parts of the Wilson coefficients $c_{fH}$ of the operators ${\cal O}_{fH}$, which generate the CP--odd Yukawa couplings $\tilde\kappa_f$ discussed below. As these CP--violating operators interfere with the SM amplitudes only in CP--odd observables, their effects on the inclusive rates are quadratic in the Wilson coefficients and therefore small; they have to be probed through dedicated angular observables, which are linear in the coefficients. The same operators contribute at the loop level to the electric dipole moments of the electron and the neutron, which provide strong indirect constraints, in particular on $c_{H\tilde W}$, $c_{H\tilde B}$ and the CP--odd top Yukawa coupling.

\underline{Measurements of the $HVV$ couplings.} 

\begin{figure}[!h]
\vspace*{-.6cm}
\centering
\hspace*{-1cm}
\begin{minipage}[c]{0.5\textwidth}\centering\includegraphics[width=\textwidth]{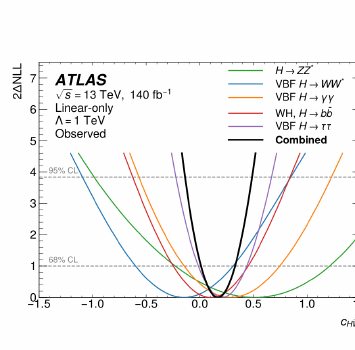}\end{minipage}\hspace*{-.3cm}
\begin{minipage}[c]{0.5\textwidth}\centering\includegraphics[width=\textwidth]{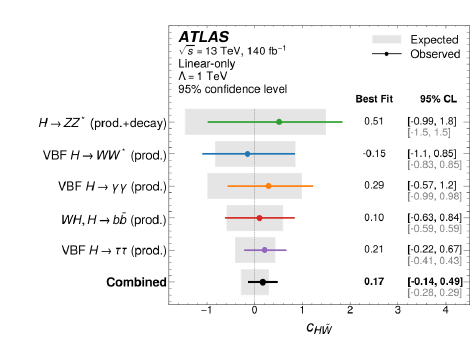}\end{minipage}
\vspace*{-5mm}
\caption{The ATLAS combination of the CP--odd observables in the $HVV$ couplings with the full Run~II data, for $\Lambda=1$ TeV and the linear terms in the Wilson coefficients only. Left: negative log--likelihood scans as a function of $c_{H\tilde W}$ for the individual channels and their combination. Right: the best--fit values and 95\% CL intervals of $c_{H\tilde W}$ in the individual channels and their combination~\cite{ATLASCPVcomb}.}
\label{fig:ATLASCPV}
\vspace*{-3mm}
\end{figure}

AS mentioned before, the angular distributions of the four leptons in the decay $H\to ZZ^*\to4\ell$ and the kinematics of the tagging jets in VBF and of the vector boson in $VH$ production~\cite{Plehn:2001nj,Hagiwara:2009wt,Djouadi:2013yb,Artoisenet:2013puc}, are sensitive to these couplings. The best sensitivity is obtained with matrix--element techniques, which exploit the full kinematical information of the events, combining the decay information with that of the VBF and $VH$ production processes~\cite{Gao:2010qx}. With the full Run~II data, CMS has combined the $H\to4\ell$, $H\to\tau\tau$ and $H\to\gamma\gamma$ channels and constrained the fractions $f_{a2}$ and $f_{a3}$ to the level of $10^{-3}$~\cite{CMSHVVanom,CMStautauHVV,CMSCPtalk}: the effective fractions are very small because the anomalous contributions grow with the momentum transfer in VBF and $VH$ production, which enhances the sensitivity. ATLAS has combined the CP--odd observables in VBF $H \! \to\! \tau\tau, WW^*$ and $\gamma\gamma$, inclusive $H\! \to \! ZZ^*$ and $WH$, $H\! \to \! b\bar b$ production, and obtains 
\bea
c_{H\tilde W} \in [-0.14,0.49]~~{\rm at~95\%CL~~for~ \Lambda=1}~ {\rm TeV},
\eea
with a best--fit value of $c_{H\tilde W}= 0.17$, improving previous constraints by more than 40\%~\cite{ATLASCPVcomb,ATLASVBFtautauCP,ATLASCPWHtalk}. As shown in Fig.~\ref{fig:ATLASCPV}, the most constraining channel is VBF production with $H\to\tau\tau$, followed by $WH$ production with $H\to b\bar b$, and the sensitivity is dominated by production processes in which the anomalous couplings grow with the momentum transfer. No sign of CP violation in the $HVV$ couplings has been found.

There is, however, an important caveat to these analyses~\cite{Djouadi:2013qya,Djouadi2014} as already noted in \S I.2.1. A CP--odd state has no tree--level couplings to $VV$ states, and the CP--odd $HVV$ couplings generated at the loop level are expected to be tiny. All processes that involve the $HVV$ couplings thus project out the CP--even component of the Higgs state, and the measured distributions can only be those of a $0^{++}$ state: in these studies, one simply verifies a posteriori that a CP--even state has been produced. If the Higgs boson is a mixture of CP--even and CP--odd states, its coupling to gauge bosons can be written as $g_{HVV}=c_V\,g_{HVV}^{\rm SM}$, with $c_V<1$, and the quantity $1-c_V^2$ gives an upper bound on the CP--odd component; the measurement of $\kappa_V$ at the 3\% level, see eq.~(\ref{eq:kVkF}) below, thus shows that a CP--odd component can be at most of the order of 5\% in this sense. This argument, made already with the Run~I data, excluded a pure pseudoscalar state at the $4\sigma$ level and showed that the observed particle is at most 68\% CP--odd at the 99\% CL~\cite{Djouadi:2013qya}.\clearpage

\underline{CP properties of the Yukawa couplings.} 

The couplings to fermions are more promising, since the CP--even and CP--odd components can both be present at tree level with similar magnitudes. The Yukawa interaction of the Higgs boson with a fermion can be written as
\beq
{\cal L}_{Hff}=-\frac{m_f}{v}\,H\,\bar f\left(\kappa_f+i\,\tilde\kappa_f\gamma_5\right)f\, ,\qquad \tan\alpha_f\equiv\frac{\tilde\kappa_f}{\kappa_f}\, ,
\label{eq:CPHff}
\eeq
where the CP--mixing angle $\alpha_f$ vanishes in the SM and $\alpha_f=90^\circ$ corresponds to a pure pseudoscalar coupling. The experimentally accessible couplings are those to $\tau$ leptons and to top quarks.

\begin{figure}[!h]
\centerline{
\begin{minipage}[c]{0.34\textwidth}\centering\includegraphics[width=\textwidth]{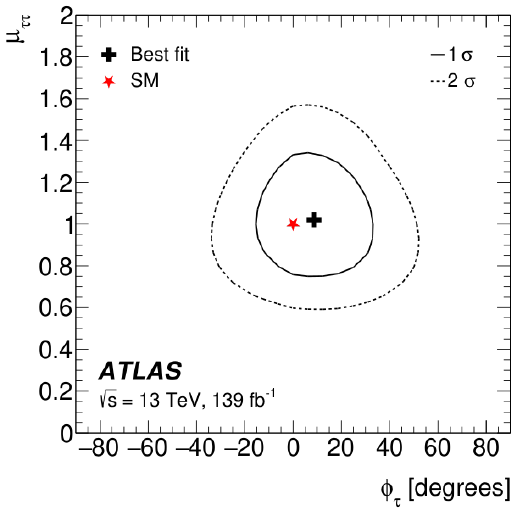}\end{minipage}\hfill
\begin{minipage}[c]{0.34\textwidth}\centering\includegraphics[width=\textwidth]{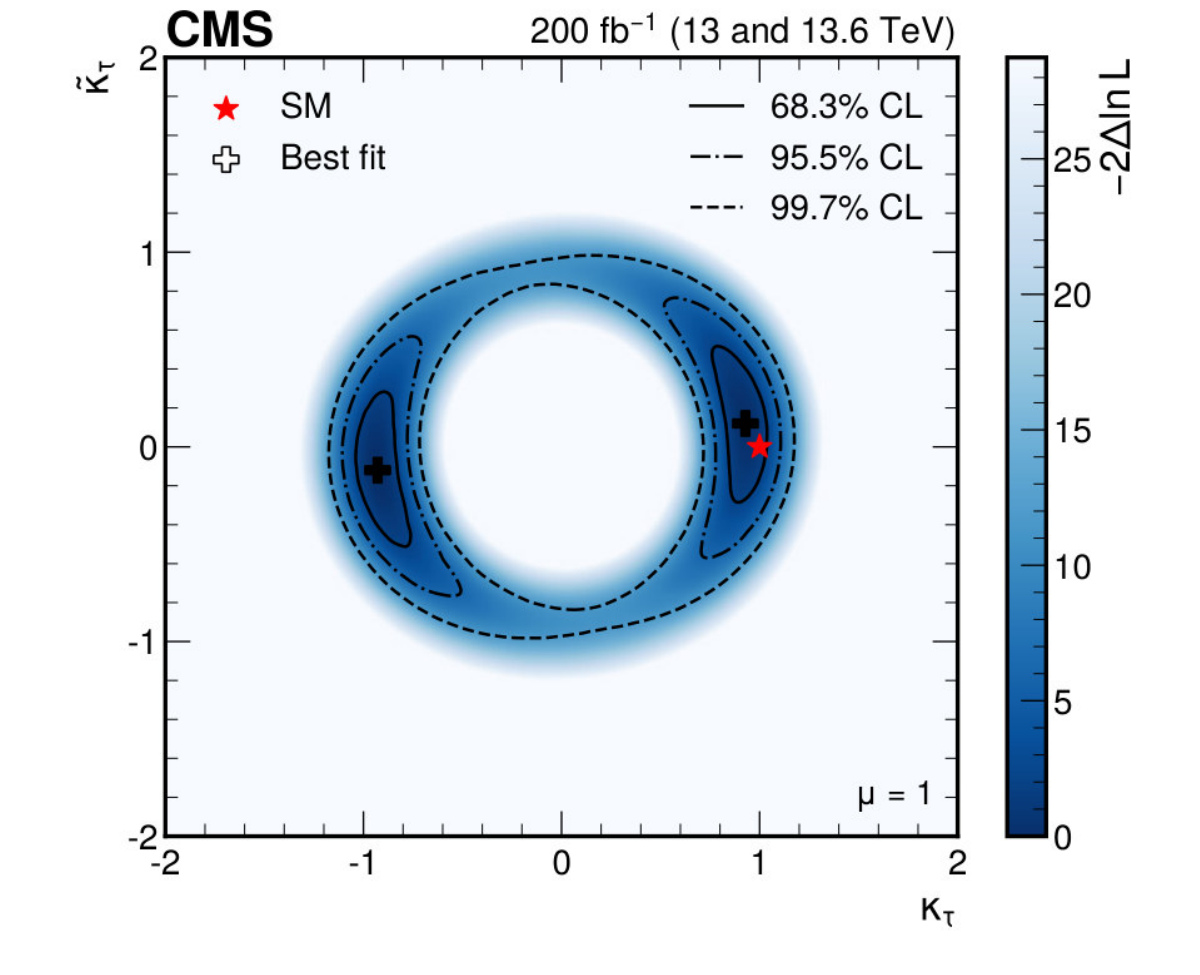}\end{minipage}\hfill
\begin{minipage}[c]{0.34\textwidth}\centering\includegraphics[width=\textwidth]{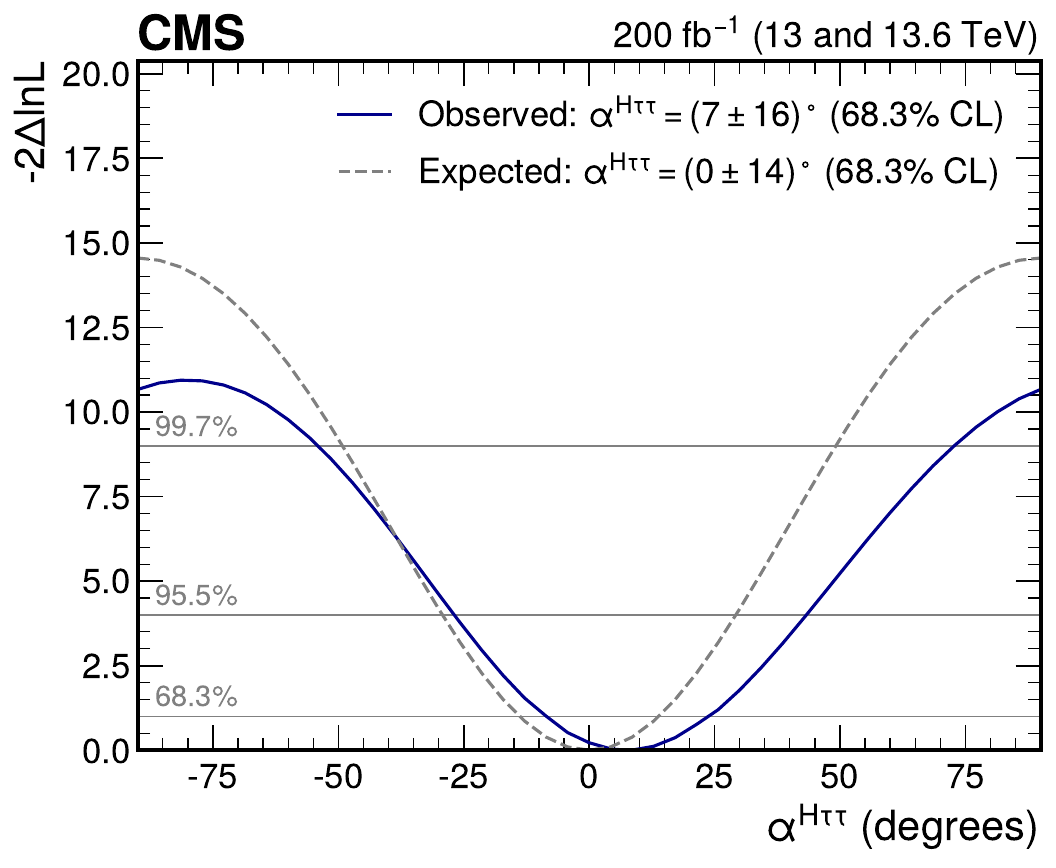}\end{minipage}
}
\caption{The CP properties of the $H\tau\tau$ coupling. Left: the 68\% and 95\% CL contours in the plane of the CP--mixing angle $\phi_\tau$ and the $H\to\tau\tau$ signal strength measured by ATLAS with the Run~II data~\cite{ATLAStautauCP}. Center: the likelihood scan in the plane of the reduced CP--even and CP--odd couplings $\kappa_\tau$ and $\tilde\kappa_\tau$. Right: the likelihood scan as a function of $\alpha^{H\tau\tau}$, from the combination of the CMS data at 13 and 13.6 TeV~\cite{CMStautauCP136}.}
\label{fig:tauCP}
\vspace*{-5mm}
\end{figure}

In the decay $H\to\tau^+\tau^-$, the CP--mixing angle is imprinted in the correlations between the transverse spins of the two $\tau$ leptons, which are analyzed through their decay products. The relevant observable is the acoplanarity angle $\phi_{CP}$ between the $\tau$ decay planes, reconstructed in the zero--momentum frame of the visible decay products from the impact parameters of the charged pions or from the momenta of the neutral pions in $\tau\to\rho\nu$ decays, whose distribution is~\cite{CMStautauCP136}
\beq
\frac{{\rm d}\Gamma}{{\rm d}\phi_{CP}}(H\to\tau^+\tau^-)\propto1-b(E^+)b(E^-)\,\frac{\pi^2}{16}\cos(\phi_{CP}-2\alpha_\tau)\, ,
\label{eq:phiCP}
\eeq
where $b(E^\pm)$ are spectral functions that depend on the $\tau$ decay modes; a CP--odd admixture shifts the phase of the modulation by $2\alpha_\tau$, while the Drell--Yan background shows no such shift. ATLAS measured $\phi_\tau=(9\pm16)^\circ$, with an expected uncertainty of $\pm28^\circ$, using the Run~II data~\cite{ATLAStautauCP}, see the left panel of Fig.~\ref{fig:tauCP}. CMS measured $\alpha_\tau=(-1\pm19)^\circ$ with the Run~II data~\cite{CMStautauCP} and $(36^{+33}_{-30})^\circ$ with 62.4 fb$^{-1}$ of Run~III data at 13.6 TeV, the combination giving (see the right panels of Fig.~\ref{fig:tauCP})~\cite{CMStautauCP136}
\beq
\alpha_\tau=(7\pm16)^\circ\, ,
\label{eq:alphatau}
\eeq
with an expected precision of $\pm14^\circ$, the best achieved so far. Both experiments exclude the pure CP--odd hypothesis by more than three standard deviations, but a sizable CP--odd admixture remains allowed. The $\tau$ Yukawa coupling is particularly interesting in this respect, as it is much less constrained by the bounds on electric dipole moments than the top Yukawa coupling, and a CP--violating phase in this coupling could contribute to electroweak baryogenesis.

\begin{figure}[!h]
\centering
\includegraphics[width=0.5\textwidth]{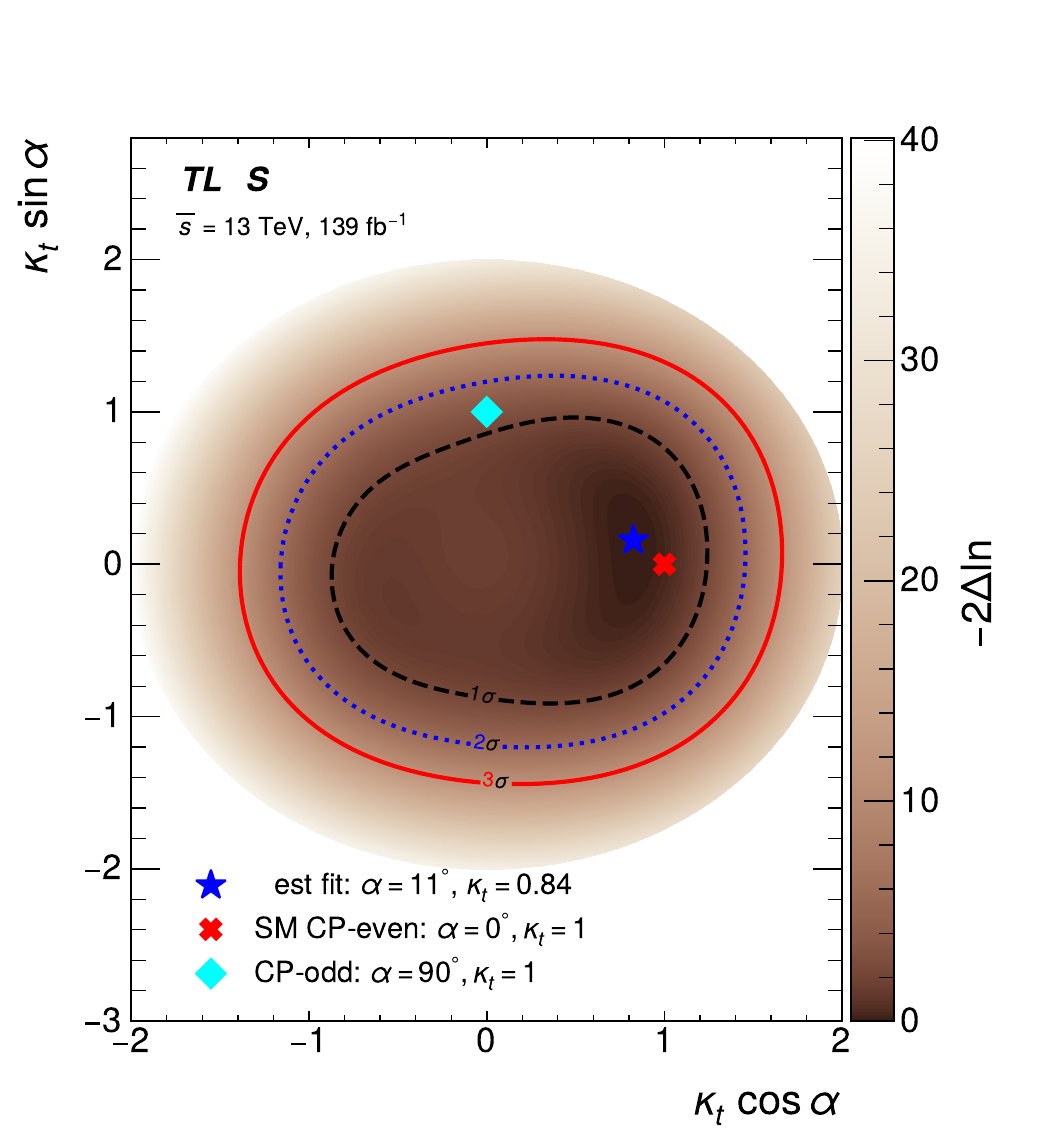}
\caption{The observed contours in the plane $(\kappa'_t\cos\alpha,\kappa'_t\sin\alpha)$ of the CP--even and CP--odd components of the top Yukawa coupling, from $t\bar tH$ and $tH$ production with $H\to b\bar b$ measured by ATLAS; the dashed, dotted and solid lines correspond to 1, 2 and 3 standard deviations, and the SM (CP--even) and pure CP--odd hypotheses are indicated~\cite{ATLASttHbbCP}.}
\label{fig:ttHCP}
\vspace*{-5mm}
\end{figure}

The CP structure of the top Yukawa coupling is probed in $t\bar tH$ and $tH$ production, where the CP--odd coupling modifies the kinematical distributions of the top quarks and the Higgs boson, and the rate of $tH$ production through the interference with the $W$ boson emission diagrams. In the $H\to\gamma\gamma$ channel, ATLAS excluded $|\alpha_t|>43^\circ$ at 95\% CL and the pure CP--odd case at $3.9\sigma$~\cite{ATLASttHCP}, and CMS measured the CP--odd fraction $f_{CP}^{Htt}=0.00\pm0.33$, excluding the pure CP--odd case at $3.2\sigma$~\cite{CMSttHCP}. In the $H\to b\bar b$ channel, ATLAS obtained $\alpha_t=11^{\circ\,+52^\circ}_{\ -73^\circ}$, compatible with the SM, the uncertainty being dominated by the modeling of the $t\bar t+b$--jets background~\cite{ATLASttHbbCP}; the corresponding constraints in the plane of the CP--even and CP--odd components of the top Yukawa coupling are shown in Fig.~\ref{fig:ttHCP}. The CP--odd component of the top Yukawa coupling is also constrained indirectly by the gluon--fusion rate, since the CP--even and CP--odd top loops contribute differently to the $ggH$ amplitude, with the form factor $A^A_{1/2}(\tau)=2\tau^{-1}f(\tau)$ for the latter, and by the bounds on the electron electric dipole moment, which are the most constraining.

In summary, the observed Higgs boson is a spin--zero particle whose couplings to gauge bosons are compatible with those of a pure CP--even state, a CP--odd admixture in these couplings being both theoretically suppressed and experimentally constrained to the level of $10^{-3}$ in terms of cross--section fractions. The couplings to fermions, where such an admixture would not be suppressed, are now measured directly in the $\tau\tau$ and $t\bar tH$ channels with a precision of 15--20 degrees for $\tau$ leptons; at the high--luminosity LHC, the precision on $\alpha_\tau$ is expected to reach about $3^\circ$~\cite{CMStautauCP136}.

\newpage

\subsubsection{Higgs pair production and the Higgs self--coupling}
\label{sec:1.3.4}

The trilinear $\lambda_{HHH}$ and quartic $\lambda_{HHHH}$ Higgs self--couplings, given in eq.~(\ref{eq:HHHcouplings}),  are uniquely determined in the SM by the Higgs mass, being proportional to $\mH^2/v$ and $\mH^2/v^2$ respectively, as both follow from the scalar potential of eq.~(\ref{Vscalar}). Measuring them is the only way to reconstruct the shape of this potential, and thus to verify the Higgs mechanism as the origin of electroweak symmetry breaking; the self--couplings also determine the dynamics of the electroweak phase transition in the early universe. Deviations from the SM values are expected in many extensions of the Higgs sector, and they can be large even when the couplings of the Higgs boson to fermions and gauge bosons are close to their SM values. The deviations of the trilinear coupling are parameterized by $\kappa_\lambda=\lambda_{HHH}/\lambda_{HHH}^{\rm SM}$, and those of the $HHVV$ coupling by $\kappa_{2V}$. The trilinear coupling can be probed in Higgs pair production, while the quartic coupling requires triple Higgs production, whose cross section is so small that it is not accessible at the LHC.

\underline{Double Higgs production at hadron colliders.} 

\begin{figure}[!h]
\centering
\includegraphics[width=0.55\textwidth]{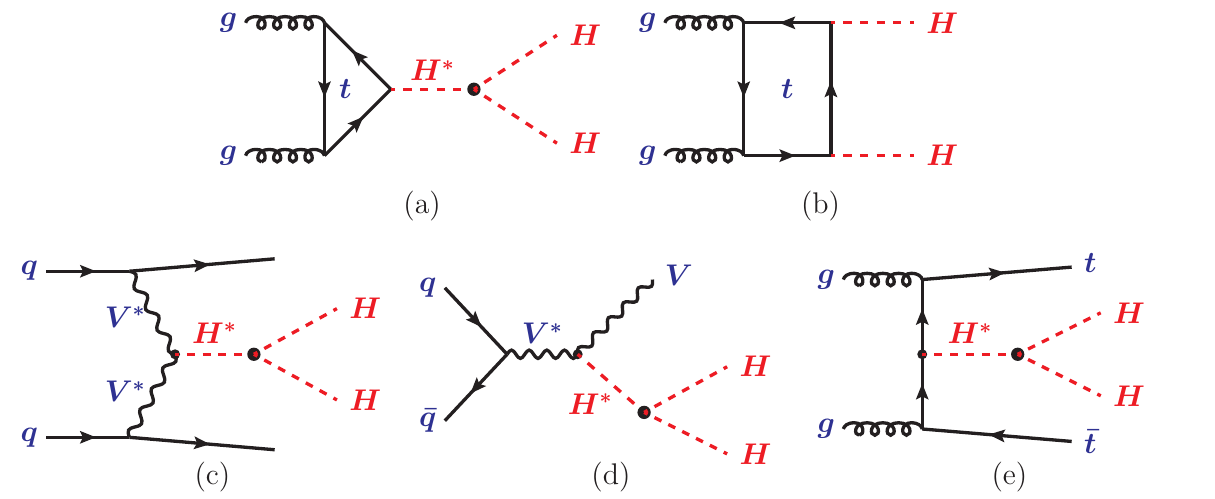}
\caption{Feynman diagrams for Higgs pair production at hadron colliders. Upper line: the triangle (a) and box (b) diagrams for the gluon fusion process $gg\to HH$. Lower line: the diagrams involving the trilinear Higgs coupling (large dot) in (c) vector boson fusion, (d) double Higgs--strahlung and (e) associated production with top quarks.}
\label{fig:HHdiagrams}
\vspace*{-5mm}
\end{figure}

The main processes for Higgs pair production at hadron colliders~\cite{Glover:1987nx,Plehn:1996wb,Djouadi:1999rca,Baglio:2012np,Frederix:2014hta,Azatov:2015oxa} are, in analogy with single Higgs production,
\bea
{\rm gluon~fusion}: & & gg\to HH\, , \nonumber \\
{\rm vector~boson~fusion}: & & qq'\to V^*V^*\to qq'HH\, , \nonumber \\
{\rm double~Higgs\!-\!strahlung}: & & q\bar q'\to qq' V^*\to VHH\, , \nonumber \\
{\rm associated~production~with~top~quarks}: & & gg,q\bar q\to t\bar tHH\, .
\label{eq:HHprocesses}
\eea
Some of the Feynman diagrams are shown in Fig.~\ref{fig:HHdiagrams}. In each process, one of the diagrams involves the trilinear Higgs coupling $\lambda_{HHH}$, through the splitting of a virtual Higgs boson into two real ones, while the other diagrams involve the couplings of the Higgs boson to fermions and gauge bosons that are probed in single Higgs production; the latter dilute the sensitivity to $\lambda_{HHH}$. In gluon fusion, the dominant process, the triangle diagram involving $\lambda_{HHH}$ competes with the box diagram in which the two Higgs bosons are radiated from the top quark loop, bottom quark loops contributing less than 1\%. In vector boson fusion, the diagram with $\lambda_{HHH}$ competes with those involving two $HVV$ couplings and the quartic $HHVV$ coupling; for $\kappa_{2V}\neq\kappa_V^2$, the cancellation between these diagrams that ensures the unitarity of the $VV\to HH$ amplitude is spoiled, and the cross section grows with the energy, which makes this process the best probe of the $HHVV$ coupling. In double Higgs--strahlung, the diagram with $\lambda_{HHH}$ competes with those in which the Higgs bosons are emitted from the gauge boson lines and with the quartic $HHVV$ coupling, and in $t\bar tHH$ production with the diagrams where both Higgs bosons are emitted from the top quark lines.

In the gluon fusion process, the hadronic cross section at LO is given by~\cite{Glover:1987nx,Plehn:1996wb,Baglio:2012np}
\beq
\sigma_{\rm LO}=\int_{\tau_0}^1d\tau~\hat\sigma_{\rm LO}(\hat s=\tau s)\int_\tau^1\frac{dx}{x}\,f_g(x;\mu_F^2)\,f_g\left(\frac{\tau}{x};\mu_F^2\right),
\label{eq:ggHHhadronic}
\eeq
with $s$ the hadronic c.m.\ energy, $\tau_0=4\mH^2/s$ and $f_g$ the gluon distribution function at a factorization scale $\mu_F$. The partonic cross section can be cast into the form
\beq
\hat\sigma_{\rm LO}(gg\to HH)=\int_{\hat t_-}^{\hat t_+}d\hat t~\frac{G_F^2\,\alpha_s^2(\mu_R)}{256\,(2\pi)^3}\left\{\left|\frac{\lambda_{HHH}\,v}{\hat s-\mH^2+i\mH\Gamma_H}\,F_\triangle+F_\Box\right|^2+\left|G_\Box\right|^2\right\},
\label{eq:ggHHpartonic}
\eeq
where $\hat s$ and $\hat t$ are the partonic Mandelstam variables, with $\hat t_\pm=-\frac{\hat s}{2}\big(1-2\frac{\mH^2}{\hat s}\mp\sqrt{1-\frac{4\mH^2}{\hat s}}\big)$.

The triangle form factor $F_\triangle$ and the box form factors $F_\Box$ and $G_\Box$, which correspond to gluon pairs with total angular momentum projections $J_Z=0$ and 2, approach constant values in the limit of an infinitely heavy top quark,
\beq
F_\triangle\to 2/3\, ,\qquad F_\Box\to-2/3\, ,\qquad G_\Box\to0\, ,
\label{eq:ggHHHTL}
\eeq
while the expressions with the complete quark mass dependence are rather lengthy~\cite{Glover:1987nx,Plehn:1996wb}. Since $\lambda_{HHH}v=3\mH^2$, the triangle contribution is suppressed by the Higgs propagator at large $\hat s$, and the destructive interference between the triangle and box contributions is strongest near the production threshold, where the amplitude almost vanishes. In the heavy--top limit, the squared matrix element is proportional to~\cite{HHLHCHWG2026}
\beq
|{\cal M}|^2\propto\frac29-\frac43\,\frac{\kappa_\lambda\mH^2}{\hat s-\mH^2}+2\,\frac{\kappa_\lambda^2\mH^4}{(\hat s-\mH^2)^2}=2\left(\frac13-\frac{\kappa_\lambda\mH^2}{\hat s-\mH^2}\right)^2\, ,
\label{eq:ggHHM2}
\eeq
which has a double zero at $\hat s=\mH^2(1+3\kappa_\lambda)$: for $\kappa_\lambda=1$, it lies at the threshold $\hat s=4\mH^2$, and for larger values of $\kappa_\lambda$ it moves to higher energies, where the gluon luminosity is still large. As a result, near the SM value, the cross section decreases when $\kappa_\lambda$ increases, $\Delta\sigma/\sigma\approx-\Delta\kappa_\lambda/\kappa_\lambda$, and it reaches a minimum for $\kappa_\lambda\approx2$--3, before rising again for larger values.

\underline{The cross sections and their sensitivities.} 

\begin{figure}[!h]
\centering
\includegraphics[width=0.58\textwidth]{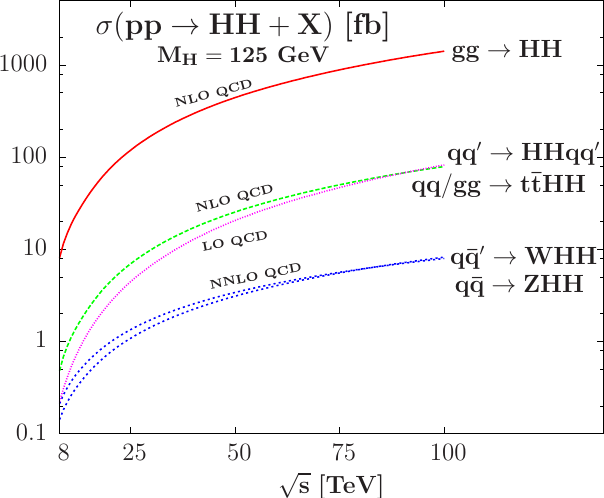}
\caption{The total cross sections for Higgs pair production at the LHC in the main channels, gluon fusion (red/full), vector boson fusion (green/dashed), Higgs--strahlung (blue/dotted) and associated production with $t\bar t$ (violet/dotted with small dots), as a function of the c.m.\ energy for $\mH=125$ GeV; from Ref.~\cite{Baglio:2012np}.}
\label{fig:HHtotal}
\vspace*{-5mm}
\end{figure}

The total cross sections of the four processes at the LHC are shown in Fig.~\ref{fig:HHtotal} as a function of the c.m.\ energy for $\mH=125$ GeV~\cite{Baglio:2012np}. The gluon fusion cross section is about one order of magnitude larger than that of vector boson fusion, which is followed by the double Higgs--strahlung and $t\bar tHH$ processes. All processes have cross sections about one thousand times smaller than the corresponding single Higgs production processes, implying that high luminosities are needed to probe them.

\begin{figure}[!h]
\vspace*{-2mm}
\centering
\begin{minipage}[c]{0.45\textwidth}\centering\includegraphics[width=\textwidth]{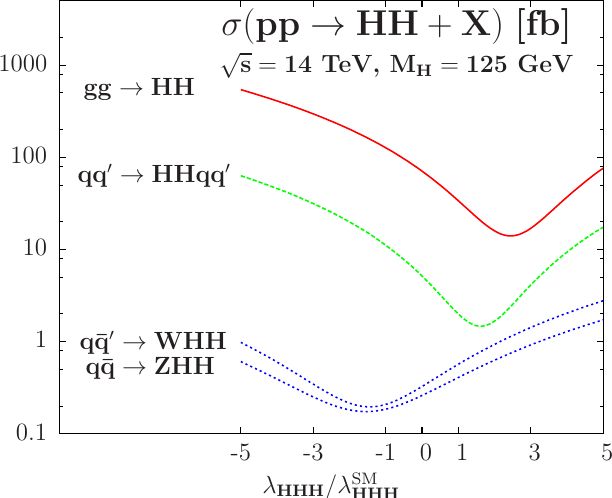}\end{minipage}\hfill
\begin{minipage}[c]{0.45\textwidth}\centering\includegraphics[width=\textwidth]{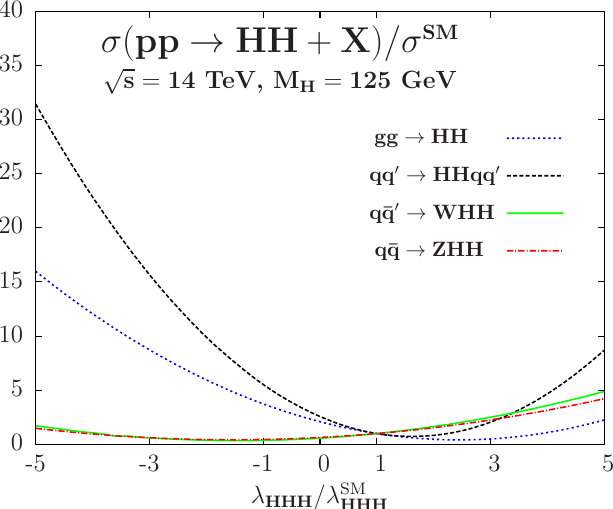}\end{minipage}
\vspace*{-2mm}
\caption{The sensitivity of the main Higgs pair production processes to the trilinear Higgs self--coupling at the LHC with $\sqrt s=14$ TeV: the total cross sections (left) and their ratios to the SM cross sections (right) as a function of $\kappa=\lambda_{HHH}/\lambda_{HHH}^{\rm SM}$; from Ref.~\cite{Baglio:2012np}.}
\label{fig:HHsens}
\vspace*{-3mm}
\end{figure}

The sensitivity of the main Higgs pair production processes to the trilinear coupling is illustrated in Fig.~\ref{fig:HHsens}, where their cross sections at $\sqrt s=14$ TeV are shown as a function of $\kappa=\lambda_{HHH}/\lambda_{HHH}^{\rm SM}$ (left), as well as normalized to their SM values (right)~\cite{Baglio:2012np}. The shapes of the cross sections are similar in all channels, with a minimum reached at $\kappa\approx-1$, 2 and 3 for Higgs--strahlung, vector boson fusion and gluon fusion, respectively. The most sensitive channel is by far vector boson fusion, in particular for small and large values of $\kappa$. The sensitivity decreases when the energy increases, as the diagrams involving the trilinear coupling are mediated by an $s$--channel Higgs propagator, which is suppressed at high energies. In gluon fusion, for instance, the cross section has to be measured with an accuracy of about 50\% to determine the trilinear coupling with an accuracy of 50\%. It was concluded in Ref.~\cite{Baglio:2012np}, from a parton--level analysis of the $b\bar b\gamma\gamma$, $b\bar b\tau\tau$ and $b\bar bWW$ final states, that the trilinear coupling could be measured within a factor of two at the high--luminosity LHC; the experiments have finally done much better as we will see.

\underline{Indirect sensitivity through single Higgs production.} 

The trilinear coupling also affects the single Higgs production and decay processes, through their electroweak radiative corrections~\cite{McCullough:2013rea,Gorbahn:2016uoy,Degrassi:2016wml,Maltoni:2017ims}. It enters at one--loop  in two ways: through process--dependent vertex and box diagrams in which a virtual Higgs is exchanged between the external Higgs boson and the other particles, which are linear in $\lambda_{HHH}$, and through the universal correction to the wave function of the external Higgs, which is quadratic in $\lambda_{HHH}$. When only $\lambda_{HHH}$ is modified, the cross section or partial width of a given process $i$ is modified with respect to its SM value by the factor~\cite{Degrassi:2016wml}
\bea
\mu_i(\kappa_\lambda)\simeq1+(\kappa_\lambda-1)\,C_1^i+(\kappa_\lambda^2-1)\,\delta Z_H\, ,\
\delta Z_H \simeq-1.54\times10^{-3}\, ,
\label{eq:C1}
\eea
where the coefficient $C_1^i$, which depends on the process and on its kinematics, describes the linear dependence on $\lambda_{HHH}$, and $\delta Z_H$ is the universal wave--function contribution. The expansion is valid for $|\kappa_\lambda|\lsim20$, beyond which perturbativity is lost. At $\sqrt s=13$ TeV, the values of $C_1^i$ are 0.66\% for gluon fusion, 0.63\% for VBF, 1.03\% for $WH$, 1.19\% for $ZH$ and 3.52\% for $t\bar tH$ production, and 0.49\%, 0.73\%, 0.82\% and 0.66\% for the $H\to\gamma\gamma$, $WW^*$, $ZZ^*$ and $gg$ decays, respectively, while they vanish for $H\to f\bar f$~\cite{Degrassi:2016wml}. The coefficients are largest for the processes with heavy particles produced close to threshold, such as $t\bar tH$ and $VH$ production, in which the exchange of a Higgs boson between the slowly moving final state particles leads to a Sommerfeld--like enhancement. For the same reason, they are larger in the kinematical regions close to threshold, for instance at small Higgs transverse momenta in $VH$ production, and they decrease with energy. For $\kappa_\lambda=5$, for instance, the $t\bar tH$ cross section is increased by about 10\%, while the gluon--fusion one is changed by only $-1\%$. 

This indirect sensitivity is weaker than the direct one, but it is complementary: it relies on the very precise single Higgs measurements, it constrains in particular the large positive values of $\kappa_\lambda$ for which the $HH$ cross section is close to its minimum, and it allows the constraints on $\kappa_\lambda$ to be combined with those on the other Higgs couplings in a global fit~\cite{McCullough:2013rea,Degrassi:2016wml}. 

The quartic coupling $\lambda_{HHHH}$ given in eq.~(\ref{eq:HHHcouplings}) can only be probed directly in triple Higgs production, the dominant process at hadron colliders being gluon fusion, $gg\to HHH$~\cite{Plehn:2005nk,Binoth:2006ym}. The process is mediated by top quark loops of pentagon, box and triangle topologies: the diagrams involving the quartic coupling, in which a virtual Higgs boson splits into three Higgs bosons, interfere with those involving one or two trilinear couplings and with those in which the three Higgs bosons are emitted from the top loop, with large cancellations. As a result, the cross section is extremely small, about 0.1 fb at $\sqrt s=14$ TeV including the NNLO QCD corrections in the heavy--top limit~\cite{deFlorian:2016sit}, and its dependence on the quartic coupling is weak: the rate is much more sensitive to the trilinear coupling than to the quartic one. 

\underline{Higher--order corrections and theoretical uncertainties.} 

As in the single Higgs case, the higher--order QCD corrections to the Higgs pair production processes are large and must be included. The status at the time of the discovery has been summarized in Ref.~\cite{Baglio:2012np}, and the cross sections obtained there are given in Table~\ref{tab:HHxs}. The vector boson fusion process was known at NLO in QCD in the structure--function approach, and has since been computed at N$^3$LO~\cite{Dreyer:2018qbw}, the corrections being small. Double Higgs--strahlung was computed at NNLO in QCD in Ref.~\cite{Baglio:2012np}, where it was found that the gluon--initiated subprocess $gg\to ZHH$, which contributes at NNLO, is sizable, in contrast to the single Higgs case. The $t\bar tHH$ process was known only at LO. For gluon fusion, the NLO corrections were known in the heavy--top limit~\cite{Dawson:1998py}; they almost double the cross section, as in single Higgs production. The total uncertainty on the gluon--fusion cross section, obtained by adding linearly the scale, PDF+$\alpha_s$ and heavy--top approximation uncertainties, was about $^{+40}_{-33}\%$ at 14 TeV~\cite{Baglio:2012np}.

\begin{table}[!h]
\begin{center}
\renewcommand{\arraystretch}{1.1}
\begin{tabular}{|c|c|c|c|c|c|}\hline
$\sqrt s$ [TeV] & $\sigma^{\rm NLO}_{gg\to HH}$ & $\sigma^{\rm NLO}_{qq'\to HHqq'}$ & $\sigma^{\rm NNLO}_{q\bar q'\to WHH}$ & $\sigma^{\rm NNLO}_{q\bar q\to ZHH}$ & $\sigma^{\rm LO}_{q\bar q/gg\to t\bar tHH}$ \\ \hline
8 & 8.16 & 0.49 & 0.21 & 0.14 & 0.21 \\
14 & 33.89 & 2.01 & 0.57 & 0.42 & 1.02 \\
\hline
\end{tabular}
\caption{The total Higgs pair production cross sections in the main channels (in fb) at the LHC with $\sqrt s=8$ and 14 TeV 
for $\mH=125$ GeV, as obtained in Ref.~\cite{Baglio:2012np}.}
\label{tab:HHxs}
\end{center}
\vspace*{-9mm}
\end{table}

The theoretical description of the dominant gluon--fusion process has made enormous progress since then; it has been reviewed in Refs.~\cite{HHwhitepaper,HHLHCHWG2026}. The NLO QCD corrections have been computed with the full top quark mass dependence~\cite{HHNLOfull,Baglio:2018lrj,Borowka:2016ypz}: compared to the heavy--top approximation rescaled by the exact LO cross section, the mass effects reduce the total cross section by about 15\% at $\sqrt s=14$ TeV and strongly modify the shape of the $HH$ invariant mass distribution at large values. The NNLO corrections, first computed in the heavy--top limit~\cite{HHNNLO,deFlorian:2015moa}, have been combined with the full top--mass dependence at NLO and with the exact real--emission contributions at NNLO in the NNLO$_{\rm FTapprox}$ prediction~\cite{GrazziniHHNNLO}; they increase the cross section by 11\% (7\%) at $\sqrt s =13$ (100) TeV, with an uncertainty from the missing top--mass effects of about 3 (5)\%, and this prediction was the recommendation of the LHCHWG until 2026. The N$^3$LO corrections in the heavy--top limit increase the cross section by a further 3\% and reduce the scale uncertainty by a factor of four, and the resummation of soft--gluon effects at N$^3$LL accuracy brings the scale uncertainty below 1\%~\cite{ChenHHN3LO,ChenHHN3LO_2,HHLHCHWG2026}; combined with the full top--mass dependence at NLO, one obtains $\sigma(gg\to HH)=39.6$ fb $\pm0.9\%$ (scale) at $\sqrt s=14$ TeV. 

The complete NLO electroweak corrections have also been calculated~\cite{HHEW}: they reduce the total cross section by only about 4\%, but they distort the invariant mass distribution, by about $+15\%$ near the threshold, where they partly lift the destructive interference between the triangle and box diagrams, and by about $-10\%$ at high invariant masses. With the scale uncertainty now at the percent level, the dominant theoretical uncertainty comes from the scheme and scale used to define the top quark mass in the loops: varying between the on--shell and $\overline{\rm MS}$ masses, it amounts to $^{+6}_{-34}\%$ for the differential cross section at $M_{HH}=300$ GeV at NLO and to about 20\% for the total cross section~\cite{Baglio:2018lrj,Baglio:2020wgt}. A complete NNLO calculation with the full top quark mass dependence, which is under way, would be needed to reduce it further. The present recommendation of the LHCHWG, which combines all these results, is given in Ref.~\cite{HHLHCHWG2026}; it shows that the total theoretical uncertainty on the gluon--fusion cross section has been reduced from about 40\% at the time of the discovery to about 20\%, dominated by the top--mass scheme.

\underline{Present experimental results.} 

\begin{figure}[!h]
\centering
\includegraphics[width=0.4\textwidth]{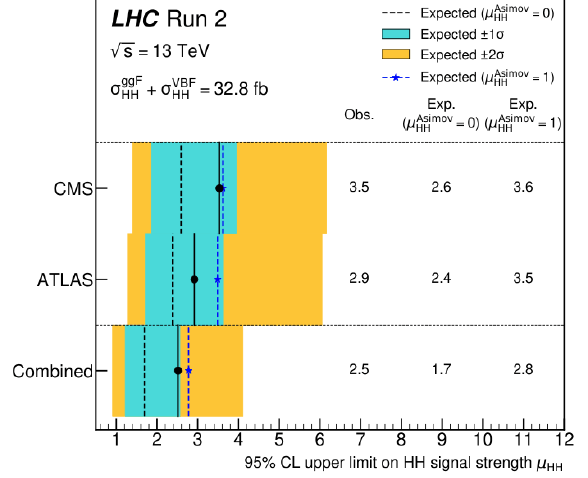}~~~
\includegraphics[width=0.45\textwidth]{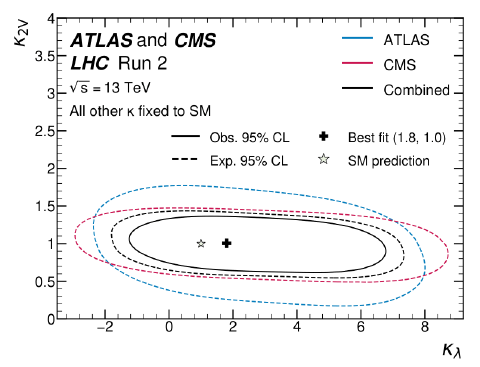}
\caption{Combination of the ATLAS and CMS searches for Higgs pair production with the Run~II data: observed and expected 95\%CL upper limits on the $HH$ signal strength (upper) and observed and expected constraints in the $(\kappa_\lambda,\kappa_{2V})$ plane (lower)~\cite{HHcomb2026}.}
\label{fig:HHcomb}
\vspace*{-5mm}
\end{figure}

The ATLAS and CMS collaborations have searched for Higgs pair production with the full Run~II data in the $b\bar b\gamma\gamma$, $b\bar b\tau\tau$, $b\bar bb\bar b$, $b\bar bVV$ and multilepton final states, in both gluon fusion and VBF. The combination of the ATLAS and CMS searches~\cite{HHcomb2026}, shown in Fig.~\ref{fig:HHcomb}, gives an upper limit of 2.5 times the SM prediction on the $HH$ signal strength at 95\% CL, with an expected limit of 1.7; the measured signal strength is $\mu_{HH}=0.8^{+0.9}_{-0.7}$, with an observed significance of 1.1 standard deviations, compared with 1.3 expected for the SM. The constraints on the coupling modifiers at 95\% CL are
\bea
-0.71<\kappa_\lambda<6.1\, ,\qquad 0.73<\kappa_{2V}<1.3\, ,
\label{eq:klk2V}
\eea
the expected ranges being $-1.3\!<\!\kappa_\lambda\!<\!6.7$ and $0.66\!<\!\kappa_{2V}\!<\!1.4$. The measurement definitely excludes $\kappa_{2V}\!=\!0$, establishing the existence of $g_{HHVV}$, a consequence of the Higgs mechanism.

\begin{figure}[!h]
\centering
\vspace*{-1mm}
\begin{minipage}[c]{0.48\textwidth}\centering\includegraphics[width=\textwidth]{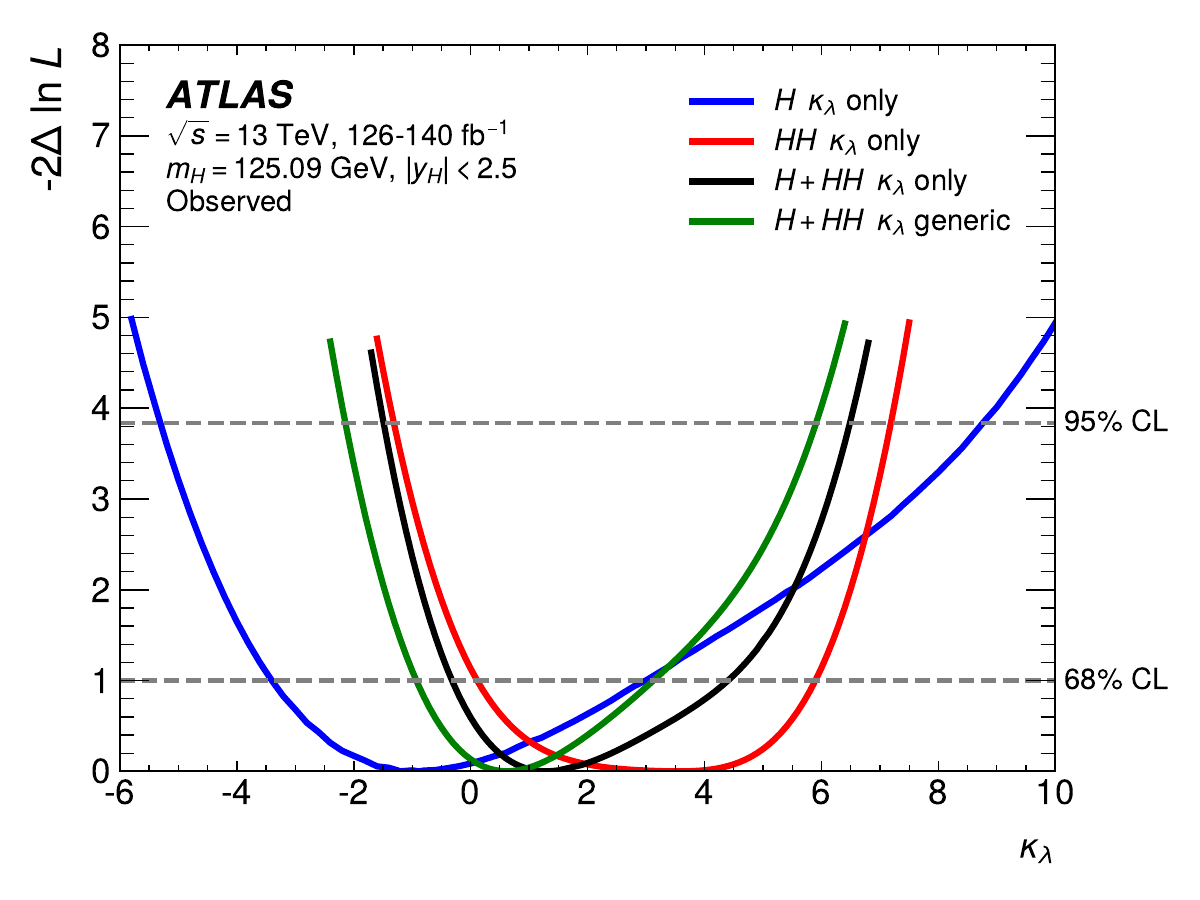}\end{minipage}\hfill
\begin{minipage}[c]{0.45\textwidth}\centering\includegraphics[width=\textwidth]{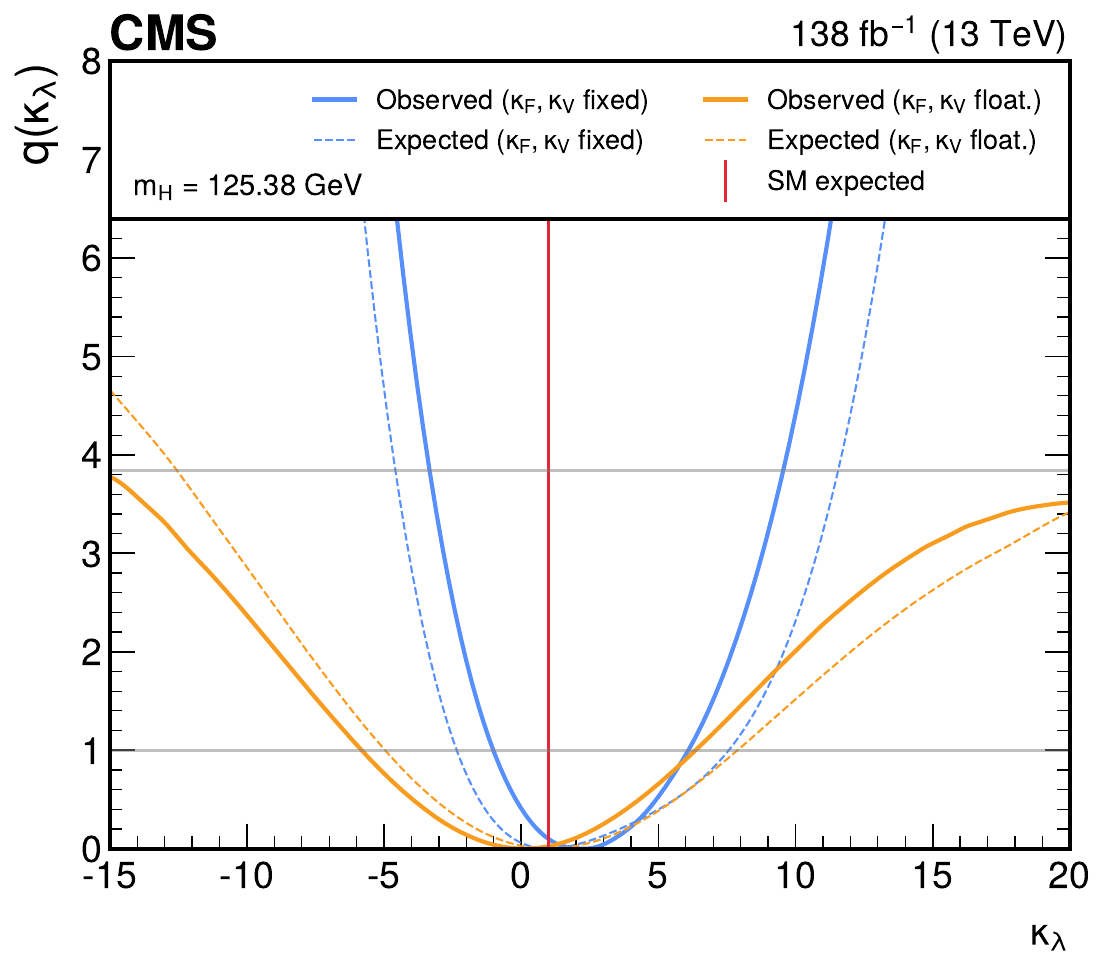}\end{minipage}
\vspace*{-2mm}
\caption{Likelihood scans as a function of $\kappa_\lambda$: from the ATLAS single Higgs, double Higgs and combined measurements (left)~\cite{ATLASlegacy2026}, and from the CMS single Higgs measurements, with the other couplings fixed to their SM values or profiled (right)~\cite{CMScomb2026}.}
\label{fig:kl}
\vspace*{-2mm}
\end{figure}

Combining the single and double Higgs measurements, ATLAS obtains $\kappa_\lambda=1.3^{+3.1}_{-1.6}$, with the interval $[-1.5,6.5]$ at 95\% CL~\cite{ATLASlegacy2026}, while the CMS combination of single Higgs measurements alone gives $\kappa_\lambda=2.1^{+4.0}_{-3.2}$~\cite{CMScomb2026}. The likelihood scans are shown in Fig.~\ref{fig:kl}; the single Higgs data constrain in particular the large positive values of $\kappa_\lambda$, where the double Higgs cross section has its minimum. When the other couplings are also left free, the constraints on $\kappa_\lambda$ are only moderately weakened, which shows the robustness of the result.

These results are already much better than the expectations of a decade ago, a consequence of the improved analysis techniques, in particular the use of machine learning for the identification of $b$ jets and $\tau$ leptons and of the $b\bar bb\bar b$ final state. The Higgs self--coupling, however, remains the least known of the Higgs couplings: the present data allow values of $\kappa_\lambda$ between about $-1$ and $6$, i.e.\ deviations of several hundred percent from the SM. At the high--luminosity LHC, the projections are that Higgs pair production can be observed and that $\kappa_\lambda$ can be determined with an accuracy of about 30--50\%~\cite{CepedaHLLHC,HHwhitepaper}; a precise measurement at the level of a few percent requires a hadron collider at higher energies, such as the FCC--hh, as will be discussed in a next chapter.

\clearpage

\newpage
\section{The Higgs sectors of supersymmetric models}\label{chap:SUSY}
\vspace*{-2mm}

\subsection{The MSSM and its Higgs sector}
\vspace*{-1mm}

\subsubsection{SUSY and the pMSSM}
\label{sec:SUSY-pMSSM}

Supersymmetry (SUSY)
\cite{Wess:1974tw,Golfand:1971iw,Drees:2004jm,Baer:2006rs,Martin:1997ns} was
widely considered as the most attractive extension of the SM. The main reason
was that  it solves the hierarchy and naturalness
problems and prevents the Higgs boson mass from acquiring very large radiative
corrections  unless an unnatural and fine adjustment of parameters is
performed.  Later on, two other  motivations for low energy SUSY  were 
recognized: the successful unification of the  three SM gauge couplings at a high scale and the 
fact that the lightest SUSY particle could be massive, electrically neutral, weakly
interacting and absolutely stable, in short, the ideal candidate for the DM
\cite{Goldberg:1983nd,Ellis:1983ew,Drees:1992am}. The most intensively studied
low energy SUSY extension of the SM is the  most economical one, the MSSM
\cite{Martin:1997ns,SUSY_2,Djouadi:1998di,Chung:2003fi} that we briefly
review below. 

In the MSSM,  one first assumes the SM gauge symmetry group 
only and associates a spin--$\frac12$ gaugino to each one of its gauge bosons: a bino $\tilde B$, 
three winos $\tilde W_{i}$ and the gluinos $\tilde g$ that correspond to the ${\rm U(1)_Y, SU(2)_L}$ and
${\rm SU(3)_C}$ groups respectively. One also assumes the minimal particle content, i.e.\ that there are only three generations of fermions without right--handed neutrinos and their spin--zero partners, the left-- 
and right handed sfermions $\tilde f_L$ and $\tilde f_R$, which mix to give the physical states  
$\tilde f_1$ and $\tilde f_2$.  For consistency reasons, namely to cancel the chiral anomalies and because a conjugate Higgs field cannot be used to give masses to both the isospin up-- and down--type fermions, 
one needs two doublets of Higgs fields $\Phi_1$ and $\Phi_2$. One then introduces their spin--$\frac12$
partners, the higgsinos $\tilde H_i$, which will mix with the gauginos  to produce the two chargino $\chi_i^\pm$  and the four neutralino $\chi_i^0$ physical states. Finally, one introduces a discrete and multiplicative symmetry called $R$--parity under which the SM particles are even and the SUSY ones are
odd \cite{Farrar:1978xj,Fayet:1974pd}. Assuming this symmetry to be conserved makes the lightest SUSY particle absolutely stable and promotes it to the status of the best candidate for a weakly interacting dark matter particle.

The most general globally supersymmetric superpotential~\cite{SUSY,SUSY_2,Martin:1997ns}, compatible with  gauge
invariance, renormalizability and $R$--parity writes  in terms of hatted
superfields, that contain both the SM particle fields and those of their superpartners, as 
\beq
{\cal W}=\sum_{\rm i,j= gen.} - Y^u_{ij} \, {\widehat {u}}_{Ri} \widehat{\Phi_2} \!  \cdot  \! {\widehat{ Q}}_j+ Y^d_{ij} \, {\widehat{ d}}_{Ri} \widehat{\Phi}_1   \! \cdot  \! {\widehat{ Q}}_j+Y^\ell_{ij} \,{\widehat{\ell}}_{Ri} \widehat{\Phi}_1  \! \cdot  \! {\widehat{ L}}_j+ \mu \widehat{\Phi}_2  \! \cdot  \! \widehat{\Phi}_1 \, . \\[-2mm].
\label{defW}
\eeq
The product between SU(2)$_{\rm L}$ doublets for Higgs, quark and lepton fields
reads $\Phi \cdot Q \equiv \epsilon_{a b} \Phi^a Q^b$; etc... where $a, b$ are
SU(2)$_{\rm L}$ indices and $ \epsilon_{12}=1 = - \epsilon_{21}$; 
$Y^{u,d,\ell}_{ij}$ are Yukawa couplings among families. The first three terms
are a generalization of the SM Yukawa interactions and the last term is a
globally supersymmetric Higgs mass term.

In order to explicitly break SUSY, one then adds a collection of soft terms that do not reintroduce quadratic divergences in the Higgs boson masses~\cite{Girardello:1981wz}: mass terms for the spin--$\frac12$ gauginos $\sum_{i=1,2,3} \frac12 M_i \tilde\lambda_i \tilde\lambda_i$, mass terms for
the  scalar fermions $\sum_i m^2_{{\tilde {f}}_i} {\tilde{f}}_i^{\dagger}{\tilde{f
}}_i$, and also mass and bilinear terms for the Higgs bosons 
$\sum_i m^2_{\Phi_i}  \Phi_i^2 + B\mu \Phi_2 \Phi_1$, as well as 
trilinear couplings between sfermions and Higgs bosons:  
\begin{align}
\label{eq:LHiggs-MSSM}
-{\cal L}_{\rm Higgs} &= m^2_{\Phi_2} \Phi_2^{\dagger} \Phi_2+m^2_{\Phi_1}  \Phi_1^{\dagger}  \Phi_1 + B \mu (\Phi_2 \! \cdot  \! \Phi_1 + {\rm h.c.} ) 
\nonumber \\ 
&+ {\sum_{\rm i,j=gen} { \left[ A^u_{ij} Y^u_{ij}  {\tilde{u}}^*_{R_i} \Phi_2  \! \cdot  \! {\tilde{Q}}_j+ A^d_{ij} Y^d_{ij}  {\tilde{d}}^*_{R_i} \Phi_1  \! \cdot  \!  {\tilde{Q}}_j +A^l_{ij} Y^\ell_{ij} {\tilde{\ell}}^*_{R_i} \Phi_1  \! \cdot {\tilde{L}}_j \ + \ {\rm h.c.} \right] }}\, .~~ \\[-10mm]. \nonumber
\end{align}
Although incomplete, since it does not have right--handed (s)neutrinos and has a
problem with the supersymmetric $\mu$ parameter which needs to be a weak scale one, this model served as a benchmark for SUSY phenomenology for decades. Nevertheless, it has a too large number of free parameters, 105
in addition to the 19 ones of the SM which, for generic values, lead to
severe problems with flavor changing neutral currents (FCNCs), additional CP--violation,  color and charge breaking
minima, etc. To cure these potential problems, a less general scenario  was introduced, the
phenomenological MSSM or pMSSM \cite{Djouadi:1998di,Djouadi:2002ze} in which one
assumes:  $(i)$ all soft SUSY--breaking parameters are real so that no 
new sources of CP--violation is introduced; $(ii)$ the sfermion mass and trilinear
coupling matrices are all diagonal,  implying the absence of FCNCs at
tree--level;  $(iii)$ equal soft masses and trilinear couplings of the two first sfermion generations  to cope with some flavor constraints.  

Making these three assumptions leads to the pMSSM with only 22 input parameters, namely: the ratio of the vevs of the two Higgs doublet fields $\tan \beta =v_2/v_1$; the two Higgs mass parameters squared $m_{\Phi_1}^2, m_{\Phi_2}^2$, which can be traded against the pseudoscalar Higgs mass $M_A$ and the higgsino mass parameter $\mu$; the three gaugino mass parameters $M_1, M_2, M_3$; the five sfermion mass parameters $m_{\tilde{q}}, m_{\tilde{u}_R}, m_{\tilde{d}_R}, m_{\tilde{l}}, m_{\tilde{e}_R}$ of the (common) first/second generations and the five of the third generation; and the trilinear couplings $A_u, A_d, A_e$ of the first/second generations and $A_t, A_b, A_\tau$ of the third one~\cite{Djouadi:1998di}. Such a
model is more predictive and easier to investigate phenomenologically.  

One can further constrain this model by requiring that the soft SUSY--breaking
parameters obey a set of universal boundary conditions at the GUT scale. The
minimal supergravity model (mSUGRA) \cite{Chamseddine:1982jx,Barbieri:1982eh,Hall:1983iz} is the most celebrated one and manages to lead to  acceptable spectra with only three parameters besides
$\tan\beta$ and the sign of $\mu$ ($|\mu|^2$ and the parameter $B$ are fixed by
the requirement of proper EWSB):  the common soft SUSY--breaking terms of all
scalar masses $m_0$, gaugino masses $M_{1/2}$ and trilinear scalar  interactions
$A_0$ defined at the GUT scale. Other constrained models, such as gauge mediated SUSY breaking (GMSB)~\cite{GMSB,GMSB_2,GMSB_3} and anomaly mediated SUSY breaking (AMSB)~\cite{AMSB,AMSB_2} models, also have a small set of input parameters at the high scale.  The various parameters at the low energy scale are
obtained through renormalization group evolution. These constrained models are, however, severely challenged by present data and require very heavy sfermions.  

Since in our study we are mostly interested in the MSSM Higgs sector, we will consider a scenario 
which is half way between mSUGRA and the pMSSM. On the one hand, we assume a common mass and
trilinear coupling for all the sfermions which makes that this sector can be
simply described by two parameters only, instead of  16 in the pMSSM: a common
mass $M_S$ for all scalar fermions, which will be identified with the SUSY scale taken to be the
geometric average  of the two stop squark masses, and the stop mixing parameter $X_t$ which is related 
to the trilinear coupling in the top/stop sector $A_t$ and the higgsino parameter $\mu$, 
\beq 
M_S = \sqrt{ m_{\tilde t_1} m_{\tilde t_2} }  \ , \quad   X_t=A_t-\mu\cot\beta \, . 
\label{eq:MS-Xt}
\eeq
We will often assume that $X_t = \sqrt {6} M_S$ in order to maximize the radiative corrections in the Higgs sector as will be seen later. We will then have a
model with only 6 free parameters besides the sfermionic ones $M_S$ and $A_t$
above, namely: $\tan\beta$ and $M_A$ for the Higgs sector and  $M_1, M_2, M_3$
and $\mu$ for the gaugino and higgsino sectors. In addition, we will make a few
simplifying and realistic assumptions that we will discuss in due time. 

We have now all elements to study the MSSM Higgs sector and its LHC implications. 

\subsubsection{The Higgs sector of the MSSM}

In the MSSM, two doublets of complex scalar fields of opposite hypercharge,  
$\Phi_1$ and $\Phi_2$, are required to break spontaneously the electroweak
symmetry. This is necessary first, for the cancellation of chiral anomalies, as a unique Higgs doublet would have introduced a charged higgsino that would spoil
this cancellation. A second reason is that one cannot generate as in the SM the
masses of the isospin  $-\frac12$ fermions with the doublet $\Phi$ and those of
isospin $+\frac12$ fermions with its conjugate field (i.e. with opposite
hypercharge) $\tilde{\Phi}= i\tau_2 \Phi^*$ since conjugate fields are not
allowed in the superpotential. Hence, a second doublet $\Phi_2$ has to be
introduced to play this role and the Higgs Lagrangian can be then written as in
eq.~(\ref{eq:LHiggs-MSSM}). The resulting Higgs potential $V_\Phi$  when 
all terms from various sources are added up the reads
\cite{Gunion:1989we,Tome2,Carena:2002es,Heinemeyer:2004gx}
\begin{eqnarray}
V_\Phi \!=\! \bar m_{1}^2|\Phi_1|^2 \! + \!  \bar m_{2}^2|\Phi_2|^2
\! - \!  \bar m_3^2\epsilon_{ij} (\Phi_1^i \Phi_2^j \! +\!  {\rm h.c.})
\! +\!  {g_2^2+g_1^2 \over 8} (|\Phi_1|^2 \! -\!  |\Phi_2|^2)^2 \! +\!  {g_2^2 \over 2} |\Phi_1^\dagger \Phi_2|^2 \, ,~~ 
\end{eqnarray}
where $\bar m_{1,2}^2 \! =\! \mu^2 \!+\! m^2_{\Phi_{1,2}}$ and $\bar m_3^2\! = \! B\mu$ are the Higgs soft
terms, $g_{2,1}$ the gauge couplings.

Already at this stage, some interesting features
of the MSSM emerge: $i)$ Its Higgs sector is a two-Higgs doublet model (2HDM) of Type II \cite{Branco:2011iw} to be discussed in the next chapter, as the field $\Phi_2$ generates the masses of the up--type quarks while $\Phi_1$ generates those of the down--type quarks and charged leptons. $ii)$ The quartic
Higgs couplings are fixed in terms of the gauge couplings and hence, contrary to
a general 2HDM  which has at least 6 free parameters, one
has only 3 free parameters in  the MSSM, $\bar m_{1}^2, \bar m_{2}^2$ and
$\bar m_{3}^2$. $iii)$  While the combinations  $\bar m_{1,2}^2$ are real, 
$\bar m_{3}^2= B\mu$ can be complex but any phase there can be absorbed into
those of the fields $\Phi_1$ and $\Phi_2$ resulting into a CP conserving MSSM
scalar potential at tree--level. $iv)$ For proper electroweak symmetry breaking, i.e.\ a potential bounded from below with a stable minimum that breaks the electroweak symmetry, several conditions have to be fulfilled, which lead to 
$m_{\Phi_1}^2 \neq m_{\Phi_2}^2$ and hence, for electroweak breaking  to occur,
one needs SUSY breaking\footnote{This provides a nice connection between EWSB
and SUSY--breaking. Note that from renormalization group running, one can obtain
$m_{\Phi_2}^2<0$ or $m_{\Phi_2}^2 \ll m_{\Phi_1}^2$ which then  triggers
electroweak symmetry breaking  (the so--called radiative breaking) \cite{Ibanez:1982fr}, making it more natural in SUSY models than in the SM.}.   

To obtain the Higgs spectrum, one  requires that the minimum of the potential $V_\Phi$  breaks the  ${\rm SU(2)_L \times U(1)_Y}$ group while preserving the electromagnetic symmetry  U(1)$_{\rm Q}$~\cite{Gunion:1984yn,Gunion:1986nh,Tome2}. The neutral components of the two Higgs fields develop vacuum expectations values 
\bea
\Phi_1 \! = \! (H_1^0,H_1^-) \! \to \! \frac{1}{\sqrt{2}} \left( v_1 \!+ \! H_1^0 \! + \! i P_1^0 , H_1^- \right) \, ,\nonumber \\
\Phi_2\!= \! (H_2^+,H_2^0) \! \to \!\frac{1}{\sqrt{2}} \left( H_2^+ , v_2\! + \! H_2^0 \! + \! i P_2^0 ~~ 
\label{eq:decomp-field}
\right)  \, , 
\eea
where $\langle H_{1,2}^0 \rangle =  v_{1,2}/\sqrt 2$ with $v_1^2+v_2^2=v^2=(246~{\rm GeV})^2$ and $\tb= v_2/v_1$. For reasons related to the perturbativity of the top and bottom quark Yukawa couplings, we will usually assume the range $1 \leq \tan\beta \leq 60$. 
Minimizing the potential at the electroweak minimum, one obtains the two conditions:
\bea
2B\mu \!&=& \! (m_{\Phi_1}^2 \! - \! m_{\Phi_2}^2) \tan 2\beta \!+ \! M_Z^2 \sin2\beta \ , \nonumber \\ 
\mu^2 \cos2\beta \! &=& \! (m_{\Phi_2}^2\sin^2\beta \! - \! m_{\Phi_1}^2 \cos^2 \beta) \! - \! \frac12 M_Z^2\cos2\beta, 
\label{min-conditions}
\eea
which lowers the number of parameters needed in the MSSM  Higgs sector to only two. To obtain the Higgs physical states and their masses, after developing 
the fields eq.~(\ref{eq:decomp-field}) into real and imaginary parts which 
correspond to, respectively, the CP--even Higgs bosons and the CP--odd Higgs and Goldstone bosons, and diagonalize the mass matrices 
\begin{eqnarray}
\label{eq:matrix-tree}
{\cal M}_R^2 \!= \! \left[ \! \begin{array}{cc} \!- \! \bar{m}_3^2 \tb \! + \! M_Z^2 \cos^2 \beta  &  \bar{m}_3^2 \! - \! M_Z^2 \sin \beta \cos \beta \\
\bar{m}_3^2 \! - \! M_Z^2 \sin \beta \cos \beta & \! -\! \bar{m}_3^2 {\rm cot} \beta \! + \! M_Z^2 \sin^2 \beta \end{array} \! \right] , \,  
{\cal M}_I^2 \! = \! \left[ \! \begin{array}{cc} \! -\! \bar{m}_3^2 \tb  &  \bar{m}_3^2 \\ \bar{m}_3^2 & \! -\bar{m}_3^2 {\rm cot} \beta \! \end{array} \! \right]\! . ~ 
\end{eqnarray}  
The pseudoscalar and charged Higgs masses are simply obtained by a rotation of angle $\beta$
\beq
M_A^2= - \bar{m}_3^2 (\tb + {\rm cot} \beta) = - 2 \bar{m}_3^2/
\sin 2\beta \, , \  \ \ \ 
M_{H^\pm}^2= M_A^2 + M_W^2 , 
\label{H+Amass:tree}
\eeq
while those of CP--even Higgs bosons are obtained from a rotation of angle $\alpha$
 \beq
M_{h,H}^2= \frac{1}{2} \left[ M_A^2+M_Z^2 \mp \sqrt{ (M_A^2+M_Z^2)^2 -4M_A^2
M_Z^2 \cos^2 2\beta } \right] , 
\label{Hmasses:tree}
\eeq
where the mixing angle $\alpha$ is given in compact form by
\beq
\alpha  = \frac{1}{2} {\rm arctan} \bigg({\rm tan} 2\beta \, \frac{M_A^2 
+ M_Z^2}{ M_A^2-M_Z^2} \bigg)\ , \ \ - \frac{\pi}{2} \leq \alpha \leq 0 \, .
\label{alpha:tree}
\eeq
Thus, the supersymmetric structure of the theory has imposed strong  constraints
on the Higgs spectrum and, out of the six parameters which  describe a 2HDM,
only two parameters, taken as $\tb$ and $M_A$, are free at
tree--level. In addition, a strong hierarchy is imposed on the Higgs mass
spectrum and, besides the relations $M_H > {\rm max} (M_A,M_Z)$ and $M_{H\pm} 
>M_W$ derived from the equations above, we have the very important tree--level
constraint on the lightest $h$ boson mass 
\beq
M_h  \leq {\rm min} (M_A, M_Z) \cdot |\cos2\beta|  \leq M_Z . 
\label{treelevelMh}
\eeq

Also, if $M_A \! \gg \! M_Z$, one obtains the equalities  $M_H \! \approx \! M_A
\! \approx \! M_{H^\pm}$ and $M_h \!= \! M_Z|\cos2 \beta|$. 

Turning to the MSSM Higgs couplings, those to the massive gauge bosons  $V=W,Z$
obtained from the kinetic terms of the $\Phi_1$ and $\Phi_2$ fields,
follow a simple pattern~\cite{Gunion:1984yn,Tome2}. They are proportional to either $\sin(\beta-\alpha)$ or
$\cos(\beta- \alpha)$ and are thus complementary, the sum of  their squares
being the square of the SM Higgs coupling $g_{HVV}^{\rm SM}$.  For large $M_A$
values, one can expand the Higgs--VV  couplings in powers of $M_Z/M_A$ to obtain
\begin{eqnarray}
g_{HVV} & \propto  & \cos(\beta-\alpha)  \stackrel{M_A \gg M_Z} \longrightarrow 
\frac{M_Z^2} {2M_A^2} \sin4 \beta \quad \ \stackrel{\tb \gg 1} 
\longrightarrow  \quad - \frac{2 M_Z^2} {M_A^2 \tb} \ \to 0 \nonumber \\
g_{hVV} & \propto & \sin(\beta-\alpha)   \stackrel{M_A \gg M_Z} \longrightarrow 1- \frac{M_Z^4} {8M_A^4} \sin^2 4\beta  \stackrel{\tb \gg 1} \longrightarrow 1- \frac{2 M_Z^4} {M_A^4 \tan^2 \beta} \to 1, 
\label{gHVVdecoup}
\end{eqnarray}
where we have also displayed the limits at large  $\tb$. One sees that for
$M_A\gg M_Z$, $g_{HVV}$ vanishes while $g_{hVV}$ reaches unity, i.e. the SM
value; this occurs more  quickly if $\tb$ is large. As for the couplings of a
$Z$ boson to two Higgs states, because of CP--invariance the two scalars must
have opposite parity and therefore  there are no $Zhh,ZHh, ZHH,ZAA$ couplings
and only the $ZhA$ and $ZHA$ couplings are allowed. The latter follow,
respectively, the $HZZ$ and $hZZ$ couplings, namely $g_{ZhA} =
\cos(\beta-\alpha)$ and  $g_{ZHA} = \sin(\beta-\alpha)$.

The couplings of the neutral Higgs bosons to up-- and down--type fermions, normalized to those of the SM Higgs boson, are given by~\cite{Gunion:1989we,Tome2}
\beq
g_{huu}\!=\!\frac{\cos\alpha}{\sin\beta}, \  g_{hdd}\!=\!-\!\frac{\sin\alpha}{\cos\beta},\ g_{Huu}\!=\!\frac{\sin\alpha}{\sin\beta},\ g_{Hdd}\!=\!\frac{\cos\alpha}{\cos\beta}, \ g_{Auu}\!=\!\cot\beta, \ g_{Add}\!=\!\tan\beta,
\label{eq:gfhlo}
\eeq
with a $\gamma_5$ factor for the pseudoscalar $A$; the couplings of the charged Higgs boson to $t\bar b$ pairs are $\propto m_t\cot\beta P_R\!+\!m_b\tan\beta P_L$ with $P_{L/R}=\frac12 (1\mp \gamma_5)$. In the limit of a very heavy $A$ boson, from eq.~(\ref{alpha:tree}), one obtains a mixing angle  $\alpha= \beta-\frac\pi2$. In  this case $h$ couplings become SM--like, $g_{hff}\to 1$,  and the couplings of the
$H,A,H^\pm$ states to isospin down--type fermions are proportional to $\tb$, while those to up--type quarks are proportional to $\cot \beta$.

In fact, for $M_A \gg M_Z$ we are in the so--called decoupling limit of the MSSM
\cite{Gunion:2002zf} in which the $h$ boson reaches its maximal mass value and
its couplings to fermions and gauge bosons  as well as its self--couplings
become SM--like. The heavier $H,A$ and $H^\pm$ states become degenerate in mass,
$M_H \! \approx \! M_A \! \approx \! M_{H^\pm}$, decouple from massive gauge bosons and couple to fermions in a similar fashion.
The decoupling  regime, which is controlled by  $\cos^2 (\beta-\alpha)$ being
close to zero or the angle $\alpha$ being close to $\beta-\frac\pi2$.

\subsubsection{Radiative corrections in the Higgs sector}
\label{sec:SUSY-RC}

The above simple picture of the MSSM Higgs sector at tree--level, with only the
two inputs $M_A$ and $\tb$, is nevertheless spoiled by large radiative
corrections: at higher orders, almost all parameters of the MSSM will in
principle enter the determination of the Higgs masses and couplings  \cite{Okada:1990vk,Ellis:1990nz,Haber:1990aw,Chankowski:1991md,Heinemeyer:1998np,Degrassi:2002fi,Carena:2002es,Allanach:2004rh,Carena:2005ek,Carena:2013ytb,Bahl:2018qog,Okada:1990gg,Ellis:1991zd,Draper:2016pys}. These corrections are summarized in this subsection.

 \underline{The ``universal'' radiative corrections to the Higgs sector}.

 The leading radiative corrections to the Higgs sector can be described by introducing a general $2\times
2$ matrix  $\Delta {\cal M}_{ij}^2$ that corrects the CP--even Higgs mass matrix
${\cal M}_{R}^2$ of eq.~(\ref{eq:matrix-tree}) and which involves the various
MSSM contributions. Fortunately, the problem can be simplified by considering
only the by far leading  radiative corrections to the  mass matrix that are
controlled by the top Yukawa coupling, $\lambda_t = \sqrt2 m_t/(v \sin\beta)$, which appears with the fourth power  \cite{Okada:1990vk,Ellis:1990nz,Haber:1990aw,Chankowski:1991md}. 
In this simple ``$\epsilon$'' approach, only a few additional
parameters, such as the average stop masses  and the
trilinear coupling $A_{t}$ will enter the Higgs sector. If only these large
contributions are considered, one obtains a very simple analytical expression
for the correction  matrix $\Delta {\cal M}_{ij}^2$ 
\begin{eqnarray} 
\label{higgscorr}  
\Delta {\cal M}_{11}^2 \sim  \Delta {\cal M}_{12}^2 \sim 0 \, , \quad \Delta {\cal M}_{22}^2 = \epsilon     \sim \! \frac{3 \bar{m}_t^4}{2\pi^2 v^2\sin^ 2\beta} \left[ \log \frac{M_S^2}{\bar{m}_t^2} \!+ \! \frac{X_t^2}{M_S^2} \left( 1 \! - \! \frac{X_t^2}{12M_S^2} \right) \right],  
\end{eqnarray}  
where $M_S$ is the SUSY scale and $X_{t}$ the stop mixing parameter, both defined in eq.~(\ref{eq:MS-Xt}) and $\bar 
m_t$ is the running ${\rm \overline{MS}}$ top quark mass introduced to account
for the leading two--loop radiative corrections in a renormalization--group improved approach~\cite{RGE-corrected,RGE-corrected_2,RGE-corrected_3}. Some subleading corrections, such as those controlled by the top and bottom Yukawa couplings~\cite{Slavich-DEgrassi-Zwirner,Slavich-DEgrassi-Zwirner_2,Slavich-DEgrassi-Zwirner_3}, the latter $\lambda_b\! = \! m_b/v \cos\beta$  becoming relevant at high  $\tb$,  can be also included in $\Delta {\cal M}_{22}^2$.

However, some of these corrections, like those proportional to $\lambda_t^2$ or $\lambda_b^2$ or those originating from the gaugino sector, enter all the $\Delta {\cal M}_{ij}^2$ terms of the correction matrix, which introduces an additional dependence on the parameters $M_{1,2,3}$. These contributions are much smaller and can be ignored to first approximation \cite{Degrassi:2002fi,Carena:2002es,Allanach:2004rh,Carena:2005ek,Carena:2013ytb,Bahl:2018qog}. 

In most cases the corrections have been calculated in the $\overline{\rm DR}$ scheme and have been implemented in codes evaluating precisely the MSSM superparticle and Higgs spectra such as {\tt SuSpect} \cite{Djouadi:2002ze}, {\tt SOFTSUSY} \cite{softsusy} and {\tt SPHENO} \cite{spheno} and a comparison of the three codes has been performed in Ref.~\cite{Allanach:2004rh}. An alternative  is  the Feynman diagrammatic approach in which the corrections were calculated with high precision in the on--shell scheme and implemented in the program {\tt FeynHiggs} \cite{FeynHiggs,Heinemeyer:1998np,Degrassi:2002fi,Bahl:2018qog,Frank:2006yh} widely used by the experimentalists.  

The evaluation of the subleading contributions and the higher order radiative corrections in the MSSM Higgs sector was a field of intense activity for two decades and the main achievements were summarized in \S II.1.3 of Tome II. Since then, further important corrections, such as the three--loop ones which modify $M_h$ by up to about half a GeV, have been calculated~\cite{Martin:2007pg,Harlander:2008ju,Harlander:2008ju_2}, and the numerical programs have been upgraded to incorporate them, as well as the resummation of the large logarithms for heavy stops in an effective field theory approach~\cite{Hahn:2013ria}. A detailed account of all these corrections and of the current status of the field is given in the recent report of Ref.~\cite{Slavich:2020zjv}. 

\begin{figure}[ht]
\vspace*{-2mm}
\begin{center}
\epsfig{figure=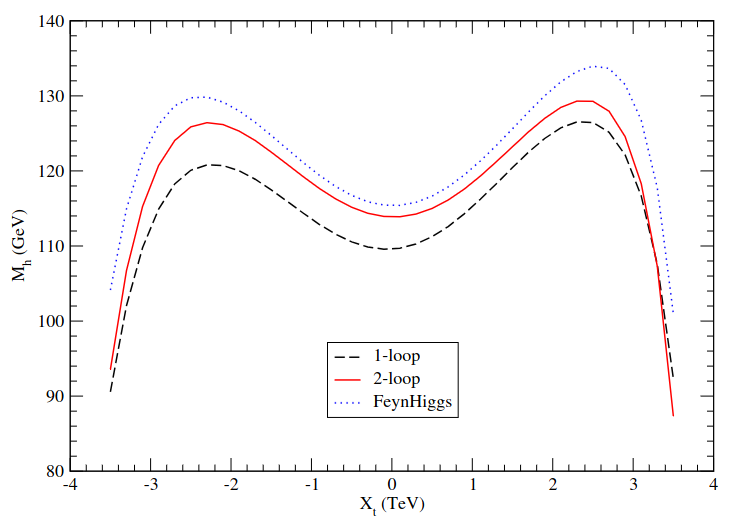,width=11cm}
\end{center}
\vspace{-5mm}
\caption[]{The lighter $h$  mass as a function of $X_t$  in the $\overline{\rm DR}$ scheme for $\tb\!=\!10$,  $M_S\!=\!M_A\!=\!1\;$TeV and $m_t\!=\!178\;$GeV.  The full and dashed lines correspond, respectively, to
the two--loop and one--loop corrected masses as calculated with  {\tt SuSpect}, while the dotted line corresponds to the two--loop $M_h$ obtained in the Feynman diagrammatic approach by {\tt FeynHiggs}.  From Ref.~\cite{Allanach:2004rh}.}
\label{figmhvsxt}
\vspace{-2mm}
\end{figure}

Let us briefly discuss the impact of the corrections in the simple  but accurate $\epsilon$ approximation. 
They are enhanced when the logarithm in the first term of eq.~(\ref{higgscorr}) is large, i.e.~at large $M_S$, corresponding to heavy stops. In addition, they are largest and maximize $M_h$ when the  trilinear stop coupling $A_t$ in the $\overline{\rm DR}$ scheme is such that 
\beq 
{\rm maximal~mixing~scenario~:} \quad X_t =A_t - \mu \cot \beta \sim 
\sqrt{6}\, M_S \, ,
\eeq
while the radiative corrections are much smaller for small values of $X_t$,   close to the 
\beq
{\rm no~mixing~scenario:}\quad X_t=0 \, . 
\eeq
An intermediate scenario,  called the ``typical--mixing scenario'', is when $X_t$ is of the same order as the SUSY scale, $X_t \simeq M_S$ \cite{benchmarks,Carena:2013ytb}.  The impact of stop mixing is exemplified in Fig.~\ref{figmhvsxt}, where $M_h$ is displayed as a function of $X_t$ for the choices $M_S=M_A=1$ TeV and $\tb=10$; the full one--loop  and dominant two--loop corrections, as calculated in the $\overline{\rm DR}$ scheme by the program {\tt SuSpect}, are shown. As can be seen, $M_h$ has a local minimum for zero stop mixing, and it increases with $|X_t|$ until it reaches a local maximum at $X_t = \pm \sqrt{6}\,M_S \sim 2.45$ TeV (it is higher for $X_t\!>\!0$) where it starts to decrease again.

\begin{figure}[!h]
\vspace*{-1mm}
\begin{center}
\epsfig{figure=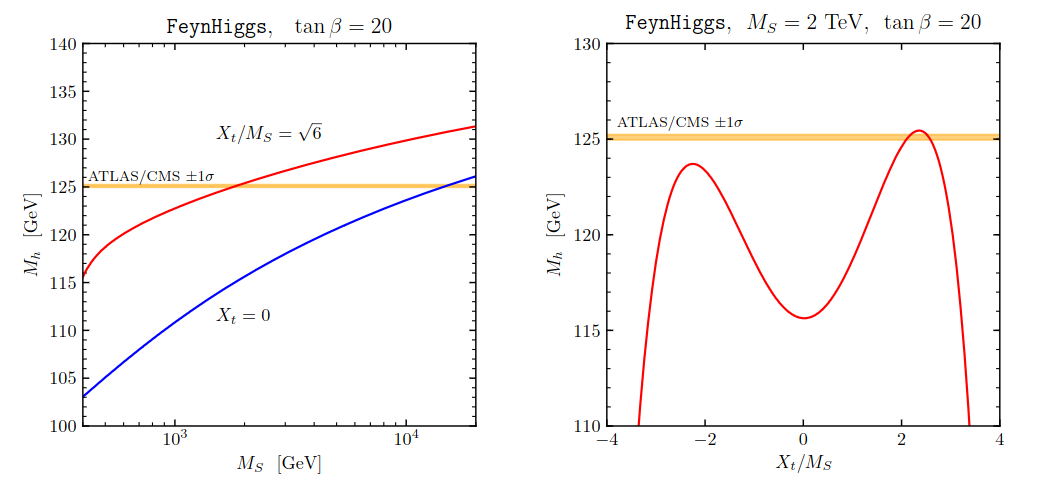,width=16cm}
\end{center}
\vspace{-8mm}
\caption[]{The lighter $h$  mass in the MSSM obtained with the program {\tt FeynHiggs}, as a function of $M_S$ (left) and of the stop mixing parameter $X_t/M_S$ (right); both parameters are defined in the $\overline{\rm DR}$ scheme at the scale $Q = M_S$; from Ref.~\cite{Slavich:2020zjv}.}
\label{figmhvsxt-OS}
\vspace{-5mm}
\end{figure}

When the radiative corrections are implemented in the on--shell scheme as is done in {\tt FeynHiggs},  maximal mixing occurs for $X_t^{\rm OS} \sim 2 M_S^{\rm OS}$, where $X_t^{\rm OS}$ and $M_S^{\rm OS}$ are the unphysical parameters obtained by rotating the diagonal matrix of the on--shell stop masses by the on--shell mixing angle; see Ref.~\cite{RC-reconciling} for a discussion. The dotted curve in the figure is obtained in the on--shell scheme, but since $M_h$ is plotted as a function of the $\overline{\rm DR}$ parameter $X_t$, the maximal $M_h$ value is roughly at the same place.  The results of a much more recent evaluation with the program {\tt FeynHiggs}, which includes most of the known higher--order effects~\cite{Slavich:2020zjv}, are shown in Fig.~\ref{figmhvsxt-OS}. The results obtained in the $\overline{\rm DR}$ and on--shell schemes are different by up to 3--4 GeV and this difference was used as an estimate of the uncertainties due to the unknown higher--order corrections.

To summarize, in the $\epsilon$ approximation introduced above, the maximal value $M_h^{\rm max}$ is given by   $M_h^2 \to  M_Z^2 \cos^2 2 \beta +\Delta {\cal M}_{22}^2$ in the  decoupling
regime with a heavy $A$ state,  $M_A\! \sim \mathcal{O}$(TeV). It can be
obtained  with the following choice of parameters: $i)$  relatively high $\tb$
values, $\tb \gsim 5$, so that $\cos^2 2 \beta \approx 1$;  $ii$) heavy stops,
i.e. values $M_S\!  \gsim \!1$--3 TeV to generate large logarithmic corrections
and $iii)$ a stop trilinear coupling $X_t=\sqrt{6}M_S$, i.e. the so--called
ma\-xi\-mal  mixing scenario that maximizes the stop loops
\cite{Carena:2005ek}. If the parameters are optimized as above, the maximal
$M_h$ value can reach the one measured at the LHC, $ M_h=125$ GeV. A theoretical uncertainty of a few GeV, which has been reduced by the most recent calculations~\cite{Slavich:2020zjv}, has to be included in addition. 

\underline{The direct corrections to the Higgs couplings to fermions}.

Another type of corrections which was important in the MSSM Higgs sector were the so--called direct corrections to the Higgs couplings to third--generation quarks and leptons, denoted by $\Delta_f$ ($f\!=\!t,b,\tau$). These corrections, which originate from loops involving sfermions and gauginos or higgsinos, modify the effective top, bottom and $\tau$ Yukawa couplings $\tilde g^\phi_f$ (with $\phi\!=\!h,H,A)$ of the neutral CP-even $h,H$ and the CP-odd $A$ states,  in the  following way
\cite{Deltab1+Deltab2,Deltab1+Deltab2_2,Deltab1+Deltab2_3,Deltab1+Deltab2_4,Deltab1+Deltab2_5}
\begin{eqnarray}
\tilde g^h_f =  \frac{g^h_f}{1\!+\!\Delta_f}\left[ 1 \!-\!
\frac{\Delta_f}{\tan\alpha\tan\beta}  \right]\!, 
\tilde g^H_f  =  \frac{g^H_f}{1\!+\!\Delta_f}\left[ 1 \!+\! \Delta_f
\frac{\tan\alpha}{\tan\beta} \right]\!, 
\tilde g^A_f =  \frac{g^A_f}{1\!+\!\Delta_f}\left[ 1 \!-\!
\frac{\Delta_f}{\tan^2\beta} \right]\!, \ \ 
\label{eq:gqresum}
\end{eqnarray}
with the reduced Yukawa couplings $g^\phi_f$ for isospin up- and down-type fermions given in eq.~(\ref{eq:gfhlo}).  Considering first  the Higgs couplings to bottom quarks, the $\Delta_b$ correction at one-loop is given by $\Delta_b  =  \Delta_b^{\rm QCD} + \Delta_b^{\rm EW}$ with the individual QCD and electroweak contributions that involve sbottom and stop loop contributions \cite{Deltab1+Deltab2,Deltab1+Deltab2_2,Deltab1+Deltab2_3,Deltab1+Deltab2_4,Deltab1+Deltab2_5}
\begin{eqnarray}
\label{Delb}
&& \Delta_b^{\rm QCD} \! =\! 
\frac{2}{3}~\frac{\alpha_s}{\pi}~m_{\tilde g}~\mu~\tan\beta~
I(m^2_{\tilde b_1},m^2_{\tilde b_2},m^2_{\tilde g})\;, 
 \hspace*{-5cm}
\\
&& \Delta_b^{\rm EW} \! =\! 
\frac{\lambda_t^2}{(4\pi)^2}~A_t~\mu~\tan\beta~
I(m_{\tilde t_1}^2,m_{\tilde t_2}^2,\mu^2)\; \!-\!\frac{1}{12\pi}\mu\tan\beta \big( \alpha_1 M_1 I_1+ 
3  \alpha_2 M_2 I_2 \big) \nonumber\\
&  I_1 & =  \frac{1}{3}I(m_{\tilde b_1}^2,
m_{\tilde b_2}^2,M_1^2) 
\!+\!\bigg( \frac{c_b^2}{2}\!+\! s_b^2\bigg)I(m_{\tilde b_1}^2,M_1^2,\mu^2) 
\!+\!\bigg( \frac{s_b^2}{2}\!+\!c_b^2\bigg) I(m_{\tilde b_2}^2,M_1^2,\mu^2) \;, \nonumber \\
& I_2 & = 
c_t^2 I(m_{\tilde t_1}^2,M_2^2,\mu^2) \!+\! s_t^2 I(m_{\tilde t_2}^2,M_2^2,\mu^2)
\!+\!\frac{c_b^2}{2} I(m_{\tilde b_1}^2,M_2^2,\mu^2)
\!+\!\frac{s_b^2}{2} I(m_{\tilde b_2}^2,M_2^2,\mu^2)  \;,  \nonumber
\label{Deltab}
\end{eqnarray}
with the strong coupling $\alpha_s$ and the top Yukawa  coupling $\lambda_t \!=\!\sqrt{2} m_t/(v\sin\beta)$; $\alpha_{1,2} \!=\! g_{1,2}^2/4\pi$ are the U(1) and  SU(2) constants.  $s_{q}/c_{q} = \sin/\cos \theta_{q}$ are the sine and cosine of the stop and sbottom mixing angles $\theta_{t,b}$, while the function $I$ is given by
\begin{equation}
I(a,b,c) = \frac{\displaystyle ab\log(a/b) + bc\log(b/c)
+ ca\log(c/a)}{(a-b)(b-c)(a-c)} \;.
\end{equation}
At high values of $\tan\beta$ and $\mu$, the SUSY--QCD corrections can modify the $b$--quark Yukawa couplings by up to a factor of two in extreme cases, while the electroweak corrections, dominated by the stop--higgsino loops, are in general smaller. 

 In the case of the Higgs coupling to tau leptons, there is no contribution from strong interaction and 
  the corresponding $\Delta_\tau$ term receives only contributions from the electroweak gauge couplings $\alpha_{1,2}$.  
The SUSY direct corrections are small in this case,  at the 10\% level at most and in general much  less. 

Similarly to what occurs for the Higgs-$b\bar b$-coupling, direct corrections also affect the Higgs-$t\bar t$  coupling  but they are suppressed by $\tb$ factors and can only be important at low $\tb$ values, $\tb\! \approx\! 1$~\cite{Deltab1+Deltab2_2,Deltab1+Deltab2_3,Pierce:1996zz,Deltab1+Deltab2_4}. The dominant SUSY corrections, $\Delta_t\! = \! \Delta_t^{\rm QCD} \!+\! \Delta_t^{\rm EW}$, are given by 
\begin{eqnarray}
\Delta_t =   \mu \cot \beta \left[ \frac{2\alpha_s}{3\pi}m_{\tilde{g}}
 I(m_{\tilde{t}_1}^2,m_{\tilde{t}_2}^2,m_{\tilde{g}}^2) + \frac{\lambda_b^2}{(4\pi)^2} A_b
I(m_{\tilde{b}_1}^2,m_{\tilde{b}_2}^2,\mu^2) \right]\; . 
 \label{eq:deltat}
\end{eqnarray}
Here, only the first (QCD) term $\propto \alpha_S m_{\tilde g}$, gives rise to potentially large contributions because in the electroweak part, $\lambda_b=\sqrt{2}  m_b/(v\cos\beta)$ is expected to be tiny for small $\tb$ values.

\begin{figure}[!h]
\vspace*{-2.3cm}
\centerline{ 
\epsfig{figure=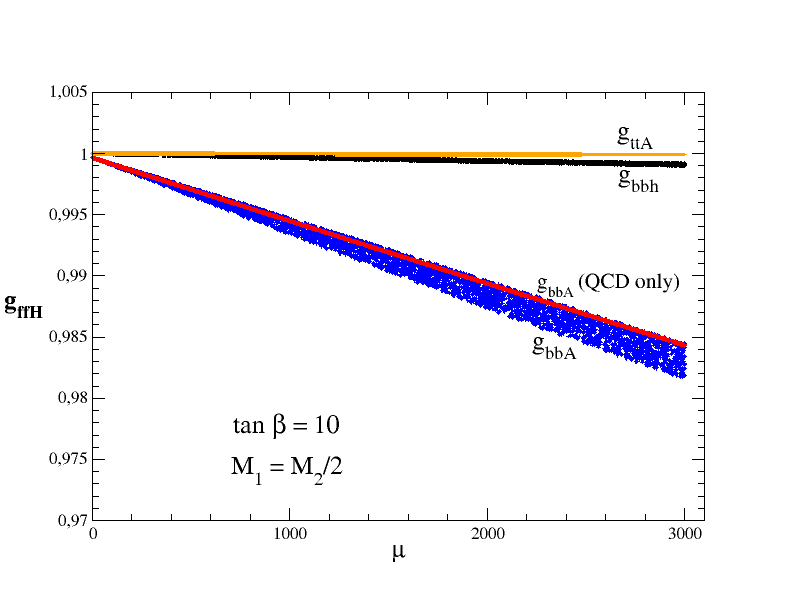,width=8.8cm} \hspace*{-10mm}
\epsfig{figure=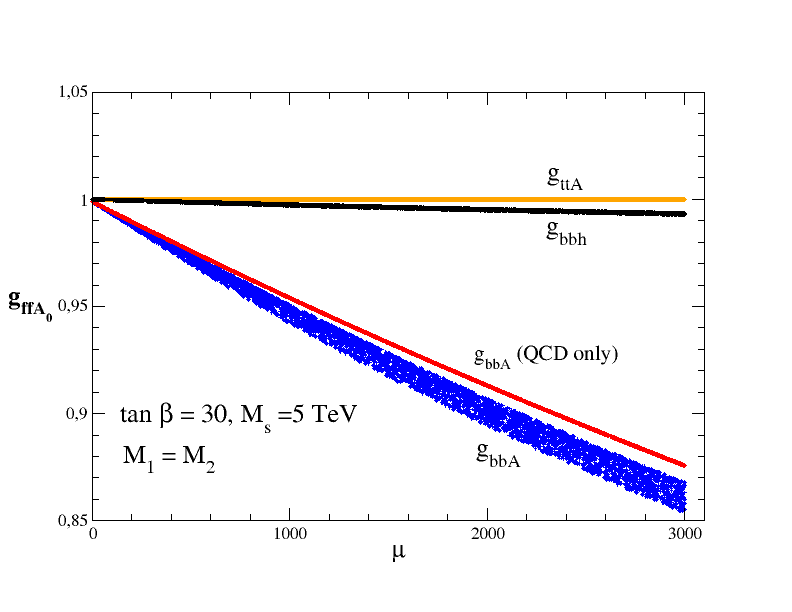,width=8.8cm}
}
\vspace*{-6mm}
\caption{The direct corrections to the coupling $g_{Ab\bar{b}}$  as a function of $\mu$ for $\tan\beta=10$ and  $M_2=2M_1$ (left) and $\tan\beta=30$ and $M_2=M_1$ (right). In red, only the SUSY-QCD correction is displayed for $m_{\tilde g}=3$ TeV,  while in blue, the additional contributions of the electroweak corrections are shown. We also display the very small corrections to $g_{ttA}$ (in orange) and $g_{bbh}$ (in black) that do not have the enhancement factors at large $\tan\beta$.}
\label{Fig:deltab1}
\end{figure}

These SUSY corrections are large only for the couplings of the heavy $A, H$ and $H^\pm$ states to third--generation quarks; the corresponding corrections for the SM--like $h$ boson decouple and are very small in general~\cite{last-SUSY-paper}.  The $\Delta_b$ corrections are enhanced at large $\tan\beta$, in particular by the stop--chargino contributions.  In Fig.~\ref{Fig:deltab1}, we illustrate the deviations in the coupling $g_{Ab\bar{b}}$ and $g_{Hb\bar{b}}$, which are similar in the decoupling regime, for two representative values $\tan\beta=10,30$ and from a scan over the $\mu$, $M_2$ parameters. Large deviations occur at high $\tan\beta$ (and $\mu$). Lower values,  $\tan\beta\simeq 3$, give tiny deviations that are not illustrated.

Note that the gluino mass is chosen as $m_{\tilde g}=3$ TeV,  above the present limit from negative LHC searches, in order to maximize deviations since, as one can see from eq. (\ref{Delb}), $\Delta^{\rm QCD}_b$ increases with $m_{\tilde g}$ as long as $m_{\tilde g} \lesssim m_{\tilde b_{1,2}}$. 

As can be seen from Fig.~\ref{Fig:deltab1}, the deviations in the coupling $g_{Ab\bar{b}} \approx g_{H b\bar b}$ remain moderate unless $\tan\beta$ is extremely large.  For instance,  for $\tan\beta\sim 30$, they can reach the level of $10\%$ for values of $|\mu|\sim 2$ TeV and even $15\%$ for $\mu$ values close to $3$ TeV. The deviation is by far dominated by the SUSY--QCD contribution.  
For completeness, we also compare the deviations in the coupling $g_{hb\bar{b}}$ of the lighter $h$ state and in the $A$ coupling to top quarks, $g_{At\bar{t}} \approx g_{Ht\bar t}$. Both deviations remain extremely small, illustrating the decoupling  of the corresponding contributions in the case of the SM-like $h$ boson and the absence of enhancement of the contribution at high $\tb$ values in the  case of the $A,H$ states.\vspace*{-2mm}

\subsubsection{The habemus MSSM} 
 
It was pointed out in
Refs.~\cite{Djouadi:2013vqa,Maiani:2013hud,Djouadi:2013uqa,Djouadi:2015jea,Bagnaschi:2015hka}
that when the measured value  of $M_h$  is taken into account and only the
dominant radiative corrections are considered, the MSSM Higgs  sector can be
again described with  two free parameters such as $\tb$ and $M_A$ as at 
tree--level. Indeed, the dominant corrections that involve the SUSY parameters
will be then  fixed by $M_h$,  leading to a rather simple parameterization of the MSSM Higgs sector. Indeed, if only the leading $\Delta{\cal M}^{2}_{22}$ entry of the correction matrix is considered, one can trade it against the measured $M_h$ value and obtain for the $H$ mass and
the angle $\alpha$ 
\begin{eqnarray} 
M_{H}^2 &= & \frac{(M_{A}^2+M_{Z}^2-M_{h}^2)(M_{Z}^2 \cos^2 {\beta}+M_{A}^2
\sin^{2}{\beta}) - M_{A}^2 M_{Z}^2 \cos^{2}{2\beta} } {M_{Z}^2 \cos^{2}{\beta}+M_{A}^2 \sin^{2}{\beta} - M_{h}^2}\, ,  \\
\ \ \  \alpha &=& -\arctan\left(\frac{ (M_{Z}^2+M_{A}^2) \cos{\beta} \sin{\beta}} {M_{Z}^2 \cos^{2}{\beta}+M_{A}^2 \sin^{2}{\beta} - M_{h}^2}\right)
\, , 
\label{eq:hMSSM} 
\end{eqnarray}
while the mass of the charged Higgs boson, which is not much  affected by
radiative corrections, is still given by 
\beq 
M_{H^\pm} \simeq \sqrt { M_A^2 +
M_W^2} \, . 
\eeq This is the hMSSM\footnote{While the name hMSSM appeared for the first time in Ref.~\cite{Djouadi:2013uqa} and was used later in \cite{Djouadi:2015jea}, the basic idea was independently realized in Refs.~\cite{Djouadi:2013vqa} and \cite{Maiani:2013hud} with the first paper chronologically earlier.} approach~\cite{Djouadi:2013vqa,Maiani:2013hud,Djouadi:2013uqa,Djouadi:2015jea}, which was shown to provide a very good
approximation of the MSSM Higgs sector.  We will use it in this review as it
simplifies  considerably the phenomenological analyses.

\begin{figure}[!h]
\centering
\includegraphics[height=0.364\textwidth]{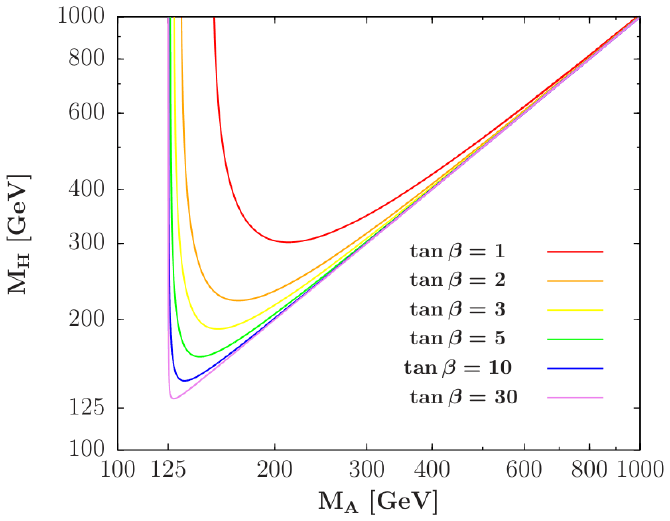}\hspace*{0.025\textwidth}\includegraphics[height=0.364\textwidth]{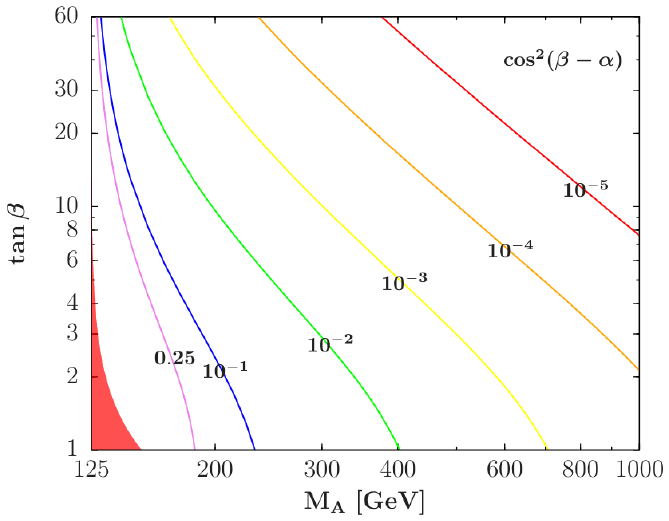}
\caption{The CP--even $H$ mass as a function of $M_A$ for representative $\tan\beta$ values (left) and the coupling squared $\cos^2(\beta-\alpha)$
in the  $[M_A, \tb]$ plane (right) in the hMSSM \cite{Djouadi:2015jea}.
}
\label{Fig:MH-alpha}
\end{figure}

In  Fig.~\ref{Fig:MH-alpha}, we describe the two main outputs of the hMSSM:
the mass $M_H$ as a function of $M_A$ for several $\tb$ values (left) and contours of $\cos^2(\beta-\alpha)$ in the $[M_A, \tb]$ plane
(right)~\cite{Djouadi:2013vqa,Djouadi:2013uqa,Djouadi:2015jea}. One sees that at high $\tb$, $\tb \gsim 10$,  $M_H$ becomes very
close to $M_A$ and $\cos^2(\beta-\alpha)$ close to zero, and hence we reach the
decoupling limit as soon as $M_A \gsim 200$ GeV. In turn, at low $\tb$, the
difference $M_H\!-\!M_A$ can be large and $\cos^2 (\beta-\alpha)$ significantly
different from zero even for $M_A \! \approx \! 400$ GeV, i.e.\ the
decoupling limit is reached slowly. 

\begin{figure}[!h]
\centering
\includegraphics[width=0.6\textwidth]{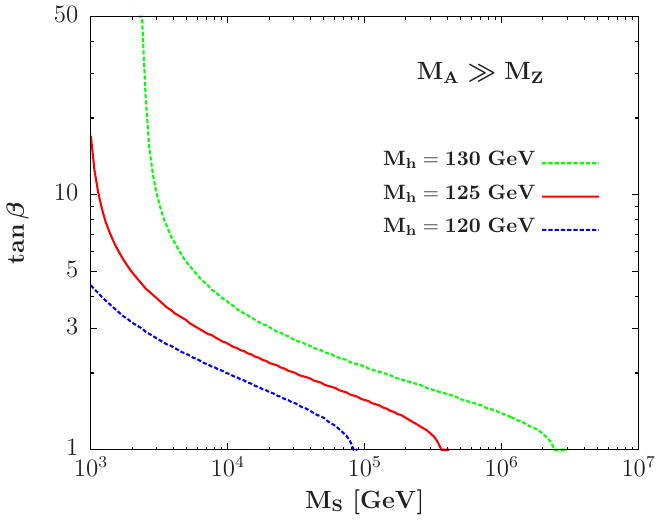}
\caption{Contour plots in the $[\tan\beta, M_{S}]$ plane in which one obtains $M_h=120, 125$ and 130 GeV in the hMSSM; the decoupling limit and maximal stop mixing are assumed~\cite{Djouadi:2015jea}.}
\label{Fig:tb-MS}
\end{figure}

An immediate  advantage of the hMSSM  is that  it allows  the possibility  to
study the low $\tb$ region of the MSSM which was  overlooked as it did not lead
to a correct $M_h$ value for reasonable SUSY spectra~\cite{Djouadi:2013vqa,Djouadi:2013uqa,Djouadi:2015jea}. This  region would be
re-opened if no assumption on the SUSY scale is made and if it can be taken as
large as possible (as in the split-SUSY scenario \cite{splitSUSY,splitSUSY_2,ArkaniHamed:2004yi,Wells:2004di,Bernal:2007uv} for instance). In
this case, values $\tb \lsim 3$ would mean extremely large $M_S$ values.  This
is shown in  Fig.~\ref{Fig:tb-MS} where we display contours
in the $[\tb, M_S]$ plane where the value $M_h\!=\!125$ GeV is obtained assuming
a (large)  uncertainty of $\pm 5$ GeV in its theoretical determination from
unaccounted subleading corrections. We have taken the limit $M_A\! \gg \!M_Z$
and assumed maximal stop mixing $X_t\!=\!\sqrt 6 M_S$ (the SM inputs are those given in chapter~1). One sees that, indeed,  while $M_S$ values close to the TeV scale can be accommodated at high $\tb$, in the low 
$\tb$ region, extremely large and unnatural values of the scale $M_S$ are
necessary to obtain  $M_h=125\pm 5$ GeV. In this case, the sfermion spectrum 
will enter only in the radiative corrections and will not affect the
phenomenology of the Higgs sector and, in our context, it can be thus simply
ignored.

The low $\tan\beta$ region can also be studied using the standard approach with benchmark scenarios, in which one looks for choices of the SUSY parameters that, using a high--precision calculation of the Higgs masses and mixing, allow one to obtain the desired value of $M_h$ in most of the $[M_A, \tan \beta]$ plane~\cite{Bagnaschi:2015hka,Carena:2013ytb}. However, as discussed above,  the values of $M_S$ required to obtain $M_h \approx 125$ GeV at $\tan\beta$ close to 1 are so large that a fixed-order calculation is inadequate, and a resummation of the large logarithmic corrections is necessary. 

\begin{figure}[!h]
\vspace*{-.2cm}
\centerline{ \includegraphics[scale=0.49]{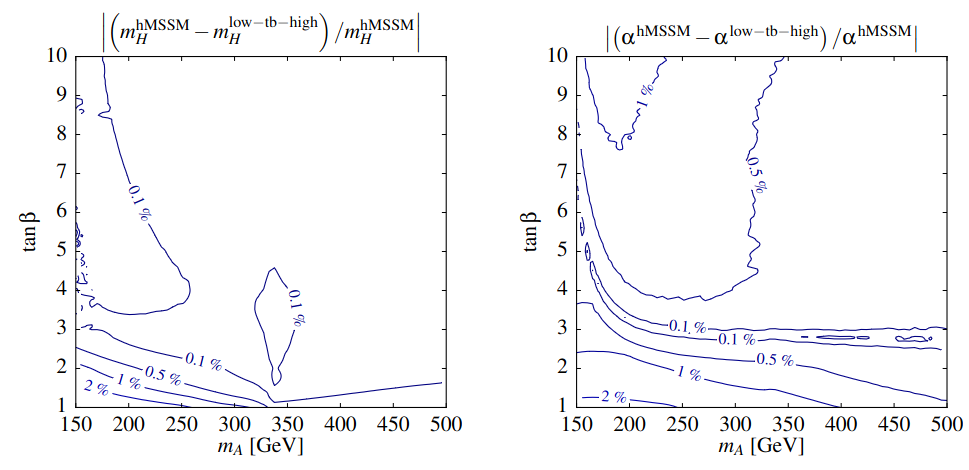} }
\vspace*{-.2cm}
\caption{Relative differences in $M_H$ (left) and $\alpha$ (right) between the predictions of  {\tt FeynHiggs} in the ``low--tb--high'' scenario and the corresponding predictions obtained in the hMSSM approach
starting from the values of $M_h$ computed by {\tt FeynHiggs}; from Ref.~\cite{Bagnaschi:2015hka}.}
\vspace*{-.3cm}
\label{fig:low-tb-high}
\end{figure}

This resummation has been performed in version 2.10.0 of the code {\tt FeynHiggs}~\cite{FeynHiggs,Heinemeyer:1998np,Degrassi:2002fi,Bahl:2018qog,Hahn:2013ria}, but with some limitations, as it is assumed that not only all superparticle masses are set to $M_S$ but also the heavy Higgs masses, while we need to consider low values of $M_A$. This benchmark scenario, called ``low--tb--high''~\cite{Bagnaschi:2015hka}, is defined for $0.5 \leq \tan\beta \leq 10$ and $50~{\rm GeV} \leq M_A \leq 500$ GeV, with all Higgs masses and mixings calculated with {\tt FeynHiggs}. In order to obtain the correct range for $M_h$ when varying the scale $M_S$ up to 100 TeV, the following choices for the mixing parameter $X_t$ have been made:  
\bea
\tan \beta \! \leq \! 2: \frac{X_t}{M_S} \!= \!2, \  
2 \!< \! \tan \beta \! \leq \! 8.6 : \frac{X_t}{M_S} \!= \!0.0375 \tan^2 \beta \!-\! 0.7 \tan \beta \!+\! 3.2, \ 8.6 \!< \! \tan \beta : \frac{X_t}{M_S} \!=\!0 \, . \nonumber 
\eea
The outcome of this scenario has been compared with the hMSSM results and a very good agreement has been found. This is exemplified in Fig.~\ref{fig:low-tb-high}, where the relative differences between the values of $M_H$ and of the angle $\alpha$ calculated in the two approaches are shown. In most cases, the agreement is better than 1\% (and sometimes at the 0.1\% level), except at $\tan\beta$ close to 1 and for $M_A\lsim250$ GeV, where the difference can reach the 2\% level. 

Hence, the hMSSM approach, although very simple and economical, provides a very good approximation of the Higgs spectrum, in particular of the Higgs masses and of the angle $\alpha$. There is nevertheless one situation in which it has to be used with caution~\cite{Chalons:2017wnz,Liebler:2018zul}: the treatment of the trilinear Higgs couplings. Two among these couplings are very important in the present Higgs searches, the $hhh$ and $Hhh$  self-couplings. In the naive approach, these couplings should be corrected by adding the dominant correction given by the piece $\Delta M_{22}^2 \equiv \epsilon$.  However, it was advocated in Ref.~\cite{Liebler:2018zul} that this simple recipe misses an important correction due to the top quark only and independent of the SUSY parameters. This purely top--induced contribution, which in fact enters all the Higgs self--couplings, can be easily included by adding to the $\epsilon$ leading correction  a constant term  $\epsilon \to \bar \epsilon = \epsilon -  m_t^4/(\pi^2v^2 \sin^2\beta)$. The two main trilinear Higgs couplings, compared to the tree-level values (with the index 0), get then corrected by the amounts \cite{Liebler:2018zul}
 \bea
\lambda_{hhh} = \lambda^0_{hhh} + 3 \cos^3 \alpha/(v \sin\beta) \times \bar \epsilon \, , \ 
\lambda_{Hhh}= \lambda^0_{Hhh} + 3 \sin\alpha \cos^2 \alpha /(v \sin\beta) \times \bar \epsilon \, .
\label{eq:Hhh}
\eea
This simple modification of the hMSSM provides an accurate description of all the Higgs self--couplings in the MSSM. However, when considering specific processes involving these couplings, like the decay $H \to hh$, there are additional momentum-dependent and kinetic corrections which need to be included in the Feynman-diagrammatic calculation to obtain a more precise prediction \cite{Liebler:2018zul}. These corrections  are again induced only by the top quark at one-loop and do not introduce a dependence on the actual supersymmetric particle spectrum. The hMSSM approach thus stays adequate also in this case.

\subsection{Implications of the lightest h boson measurements} 

\subsubsection{Implications of the value $\mathbf{M_h}$=125~GeV}

The measurement of the mass that accompanied  the observation of the Higgs boson, which we identify here with the lightest state $h$ of the MSSM, had immediate and extremely important implications on the SUSY spectrum~\cite{paper1,paper2,papers-mass,papers-mass_2,papers-mass_3,Stop2,Arbey:2012bp,Djouadi:2013lra}. In this subsection, we discuss these implications  considering first the phenomenological MSSM  \cite{Djouadi:1998di} in which the relevant  soft SUSY parameters are allowed to vary freely (but with some restrictions)  and, then,  constrained MSSM scenarios such as the minimal supergravity (mSU\-GRA) \cite{Chamseddine:1982jx,Barbieri:1982eh,Hall:1983iz}, the gauge mediated (GMSB) \cite{GMSB,GMSB_2,GMSB_3}  and  the anomaly mediated (AMSB) \cite{AMSB,AMSB_2} supersymmetry breaking models (for a review of these models, see Ref.~\cite{Tome2}). We also discuss the implications of such an $M_h$ value for scenarios in which  the supersymmetric spectrum is extremely heavy, the so--called split SUSY \cite{splitSUSY,splitSUSY_2} or high--scale SUSY models  \cite{high-scale,high-scale_2}. 

\underline{Implications for the phenomenological MSSM}.

We first consider the pMSSM, with the 22 free parameters described in \S\ref{sec:SUSY-pMSSM}: besides $\tb$ and $M_A$, the higgsino mass $\mu$, the three gaugino masses $M_{1,2,3}$, the diagonal left and right sfermion mass parameters $m_{ {\tilde f}_{L,R}}$ and the trilinear sfermion couplings $A_f$. 

As discussed above, an estimate of the upper bound  on $M_h$ can be obtained by 
including the corrections that involve only the parameters $M_S$ and $X_t$.
However, to be more precise, one could scan the full pMSSM 22 parameter space
in order to include the subleading corrections. To do so, one can use RGE programs such as {\tt SuSpect}~\cite{Djouadi:2002ze}, which calculate the Higgs and superparticle spectra in the MSSM including the most up--to--date radiative corrections~\cite{Allanach:2004rh}. 

To obtain the value $M_h^{\rm max}$ with the full radiative corrections, a large scan 
of the pMSSM parameters in an uncorrelated way was performed \cite{paper1,paper2} 
in the  domains:
\begin{eqnarray}
\vspace*{-6mm}
1\leq \tb \leq 60 \, , \  50~{\rm GeV} \leq M_A \leq 3~{\rm TeV}\, , \quad 
 -9~{\rm TeV} \leq A_t, A_b, A_\tau  \leq 9~{\rm TeV} \; ,~~~~  \nonumber \\
~~~50~{\rm GeV} \leq m_{\tilde f_L}, m_{\tilde f_R}, M_3 
\leq 3~{\rm TeV}\, , \quad  
50~{\rm GeV} \leq M_1, M_2, |\mu|  
\leq 1.5~{\rm TeV}. \quad \quad \\[-10mm] \nonumber
\label{scan-range}
\vspace*{-8mm}.
\end{eqnarray}
\vspace*{-8mm}

\begin{figure}[!h]
\centering
\vspace*{-1mm}
\includegraphics[height=0.35\textwidth]{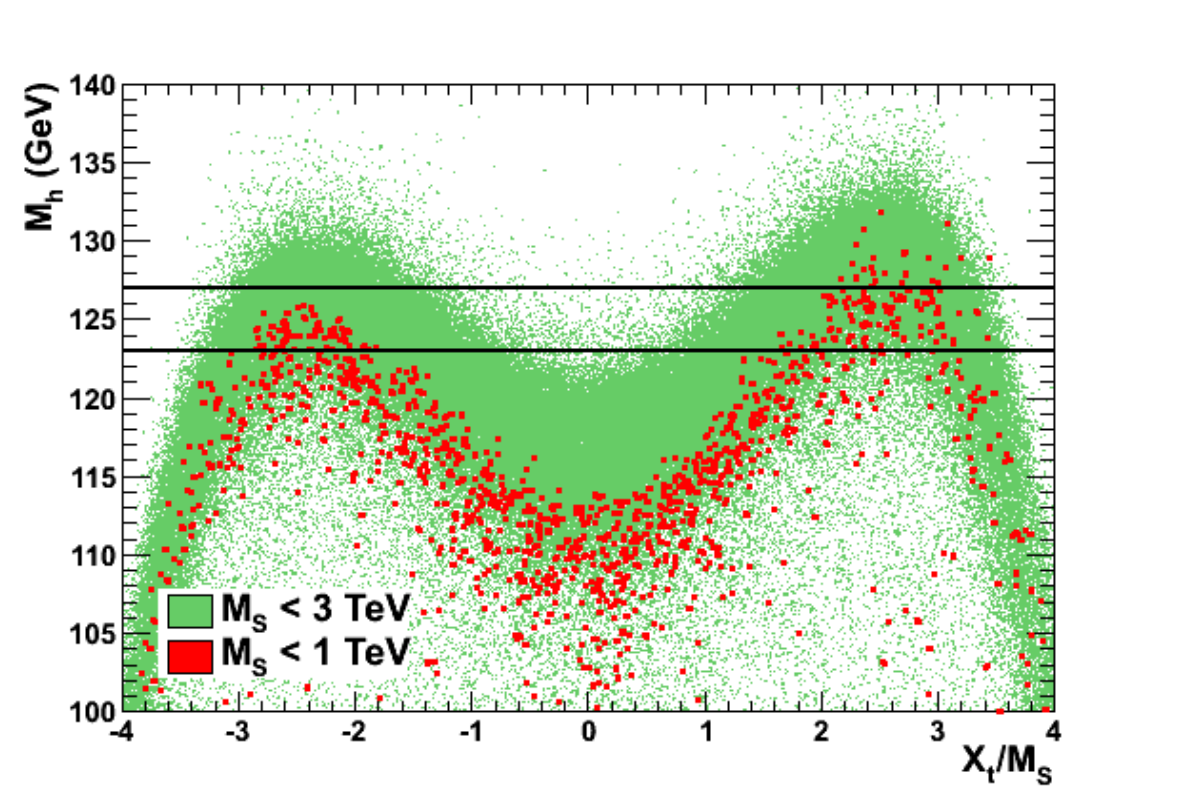}\hspace*{-0.5cm}\includegraphics[height=0.35\textwidth]{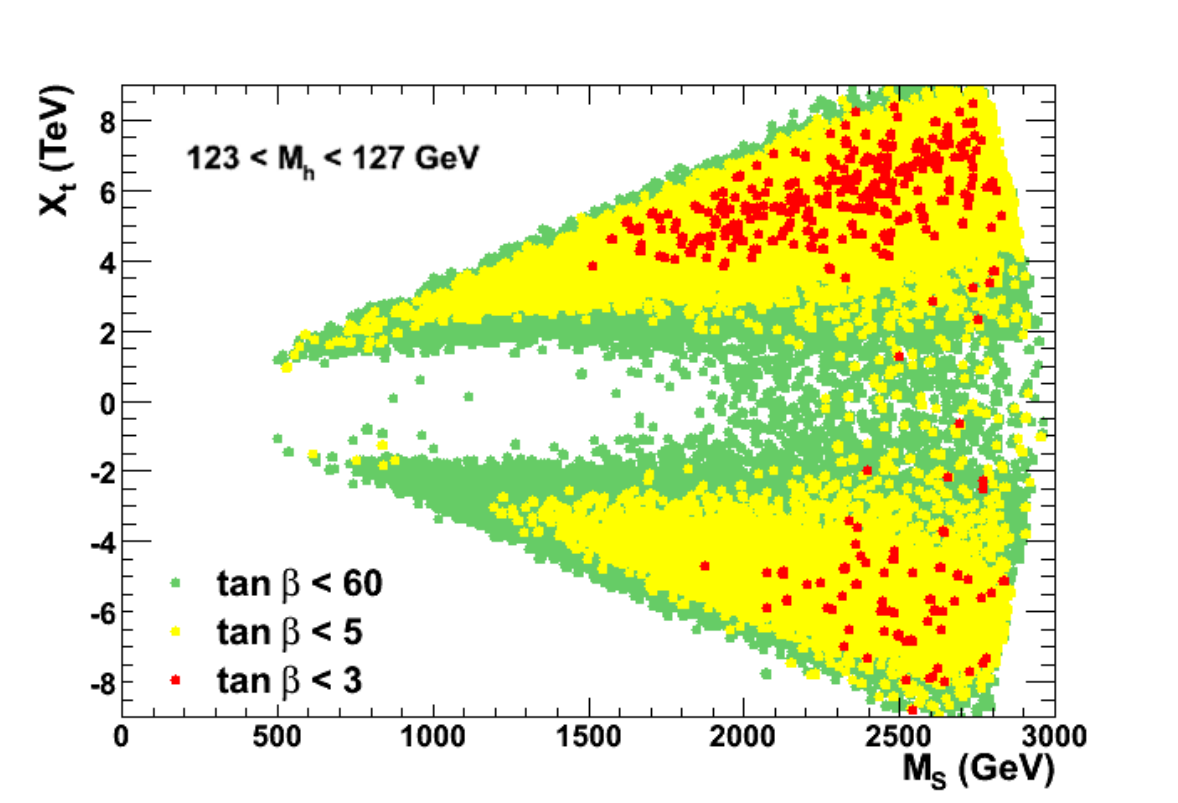}
\vspace*{-2mm}
\caption{The maximal value of the $h$ boson mass as a function 
of $X_t/M_S$ in the pMSSM when  all other soft SUSY--breaking parameters 
and $\tb$ are scanned  (left)
and the contours  123 $<M_h<$127 GeV in the $[M_S,X_t]$ plane for some
$\tan\beta$ values (right); from Ref.~\cite{paper1}.}
\label{Fig:pMSSM}
\vspace*{-3mm}
\end{figure}

The results are shown in Fig.~\ref{Fig:pMSSM} where, in the  left--hand side,  the
obtained maximal value $M_h^{\rm max}$ is displayed as a
function of the ratio of  parameters $X_t/M_S$. The resulting values are compared with the mass range $123~{\rm GeV} \leq M_h \leq 127~{\rm GeV}$
when  the parametric uncertainties from the
SM inputs such 	as the top quark mass and the  theoretical uncertainties in
the determination of $M_h$ (which amounts to $\approx \pm 2$--3 GeV in general) are included. 
 
For $M_S \! \lsim \! 1$ TeV, only the scenarios close to maximal  
mixing $X_t/M_S \approx \sqrt 6$ survive. The no--mixing scenario $X_t \approx 0$ 
is ruled out for $M_S
\lsim 3$ TeV, while the typical mixing scenario, $X_t \approx M_S$, needs large $M_S$ and moderate
to large $\tan\beta$ values.  From the scan, one obtains a maximum $M_h^{\rm max}$=136, 126 and 123 GeV with maximal, typical and zero mixing, respectively.

The implications for the lightest stop mass $m_{ \tilde t_1}$ are shown in the right--hand side of Fig.~\ref{Fig:pMSSM}, where the contours 
in the $[M_S,X_t]$ plane in which one obtains $123 \! < \! M_h \! < \! 127$~GeV from the scan are given; the regions with $\tan\beta 
\lsim 3, 5$ and 60 are highlighted. One sees again that a large part of the parameter
space is excluded  if the $M_h$ constraint is imposed. In particular,  
large $M_S$ values, in general corresponding to large $m_{\tilde t_1}$ are favored.
However, as $M_S\! = \! \sqrt { m_{\tilde t_1} m_{\tilde t_2}}$, the possibility that 
$m_{\tilde t_1}$ is of the order of a few 100
GeV was still allowed, provided that stop mixing (leading to a significant
$m_{\tilde t_1}, m_{\tilde t_2}$ splitting) is large \cite{paper2,Stop2}. 

Masses above 1 TeV for the scalar partners of the light quarks and for the gluinos are also required by the direct searches for SUSY particles at the LHC~\cite{LHC-SUSY,Craig}, confirming the need for high $M_S$ values. Relatively light stops, as well as electroweak sparticles such as sleptons, charginos and neutralinos, are nevertheless still possible, allowing for a ``natural SUSY'' scenario~\cite{NSUSY,NSUSY_2} despite the value $M_h \approx 125$ GeV, although the LHC searches~\cite{LHC-SUSY,Craig} are now also constraining this scenario further and further.
 
\underline{Implications for constrained MSSM scenarios}. 

In constrained MSSM scenarios (cMSSM),  the various soft SUSY--breaking parameters 
obey a number of universal boundary conditions at a high energy scale, thus reducing 
the number of basic input parameters to a handful~\cite{Chamseddine:1982jx,paper1}. The various soft SUSY--breaking 
parameters are evolved via the MSSM renormalization group equations down to the low  
energy scale $M_S$ where the conditions of proper electroweak symmetry breaking
are imposed. 

Three classes of such models have been widely
discussed in the literature. There is first
the minimal supergravity (mSUGRA) model \cite{Chamseddine:1982jx,Barbieri:1982eh,Hall:1983iz} in which  
SUSY--breaking is assumed to occur in a hidden sector which communicates with the 
visible sector only via flavor-blind gravitational interactions, 
leading to universal soft breaking terms, namely a common $m_{1/2}, m_0, A_0$
values for the gaugino masses, sfermion masses and sfermion trilinear couplings. 
Then come the gauge mediated \cite{GMSB,GMSB_2,GMSB_3} and anomaly mediated \cite{AMSB,AMSB_2}   
SUSY--breaking (GMSB and AMSB) scenarios  in which
SUSY--breaking is communicated to the visible sector via, respectively,
 gauge interactions and a  super-Weyl anomaly.

These models are described by $\tb$, the sign of $\mu$ and a few continuous
parameters. Besides allowing for both signs of $\mu$, requiring  $1\leq\tan
\beta\leq 60$ and, to avoid excessive fine--tuning in the EWSB
conditions,  imposing the bound  $M_S =M_{\rm EWSB} < 3~{\rm TeV}$,  
we  adopt  the  following ranges for the input parameters of these 
scenarios: 
\bea
{\rm mSUGRA}: & 50~{\rm GeV} \leq m_0 \leq  3~{\rm TeV} \, , \ 50~{\rm GeV} \leq m_{1/2} \leq 3~{\rm TeV}\, ,  \ |A_0| \leq 9~{\rm TeV} \, ; \nonumber \\ 
{\rm GMSB}:  & 10~{\rm TeV} \leq \Lambda \leq 1000~{\rm TeV}\, , \  1 \leq M_{\rm mess} / \Lambda
\leq 10^{11} \, ,  \ N_{\rm mess} = 1 \, ; \\ 
{\rm AMSB}: & 1~{\rm TeV}  \leq m_{3/2} \leq {\rm 100}~TeV\, ,  50~{\rm GeV} \leq m_0 \leq {\rm 3}~ TeV
\, . \nonumber
 \eea
Hence, in contrast to the pMSSM,  the various parameters which enter the radiative 
corrections to $M_h$  are not all independent in these constrained scenarios, 
as a  consequence of the relations between SUSY breaking parameters
that are set at the high--energy scale and  the requirement that electroweak
symmetry breaking is triggered radiatively for each set of input parameters.  
The additional constraints  make that it is not possible to freely 
tune the parameters that enter the Higgs sector to obtain the pMSSM maximal value of 
$M_h$. In order to obtain even a rough determination of 
$M_h^{\rm max}$  in a given constrained SUSY scenario, it is necessary to scan
through the allowed range of values for the basic input parameters.

\begin{figure}[!h]
\centering
\includegraphics[height=0.35\textwidth]{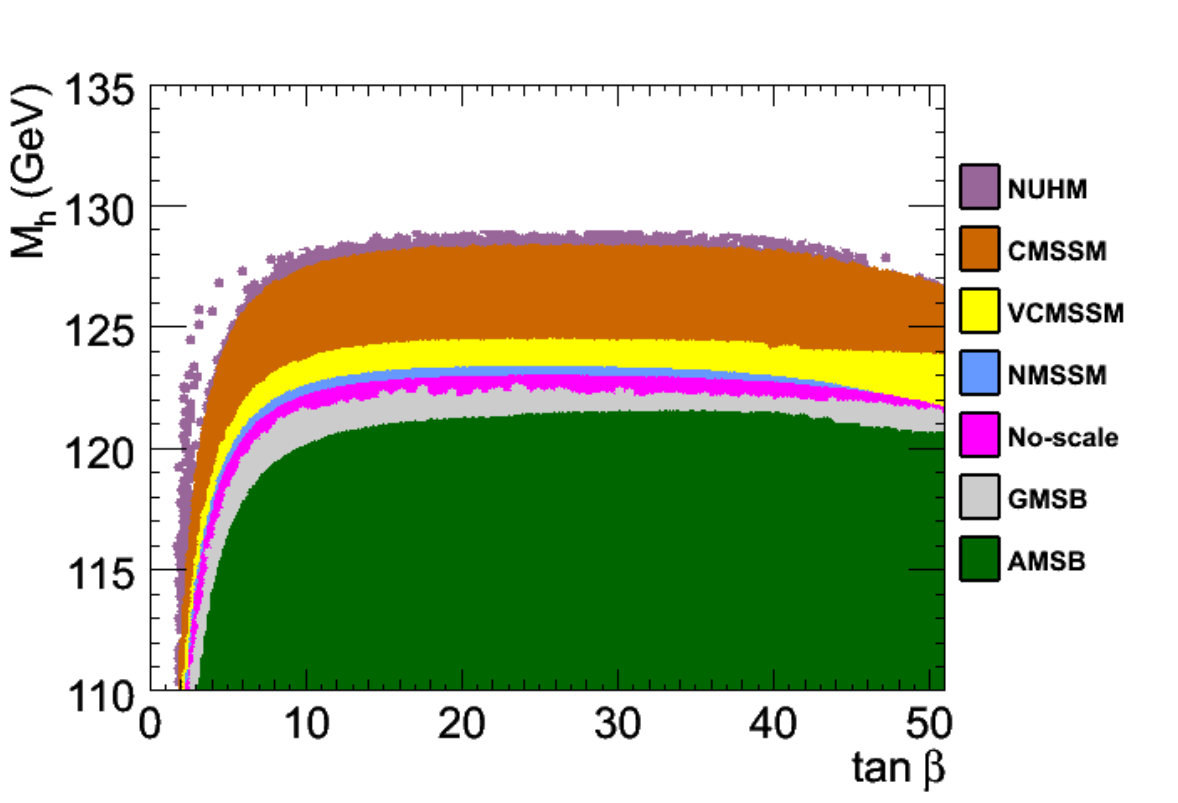}\hspace*{-2mm}\includegraphics[height=0.35\textwidth]{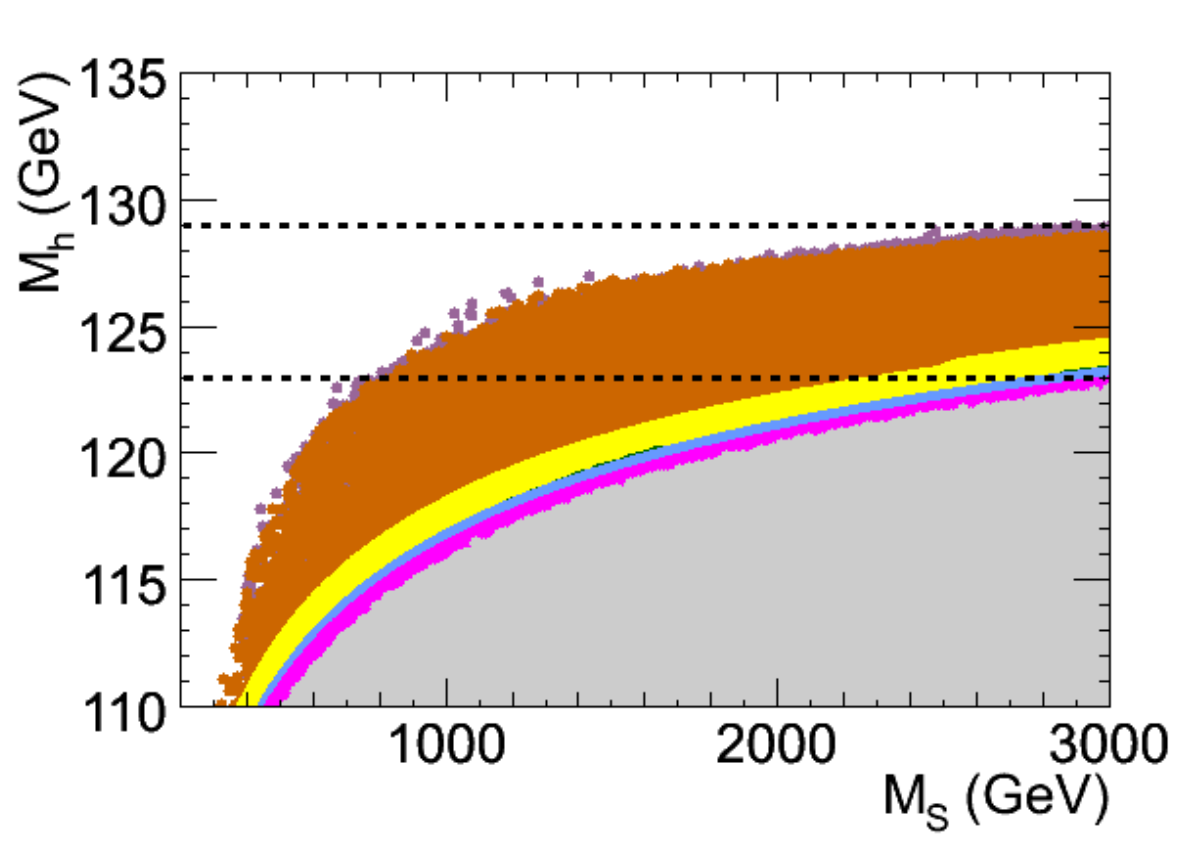}
\vspace*{-2mm}
\caption{The maximal value of the $h$ boson mass as a function 
of $\tb$ (left) and $M_S$ (right) with a scan of all other parameters
in various constrained MSSM scenarios.  The range $123\! < \! M_h\! <\! 129$ GeV 
for the light $h$ boson mass is
highlighted. From Ref.~\cite{paper1}.}
\label{Fig:cMSSM}
\vspace*{-4mm}
\end{figure}

Using again the program {\tt Suspect}, a  full scan  of these scenarios has been 
performed in Ref.~\cite{paper1} and the results for $M_h^{\rm max}$ are shown in the 
left-hand side
of Fig.~\ref{Fig:cMSSM}  as a function of $\tan\beta$, the  input
common to all models, and in the right-hand side as a function of $M_S$. 
In the adopted parameter space of the models and with the
central values of the SM inputs, the obtained upper $h$ mass value  is 
$M_h^{\rm max} \approx $ 121 GeV in the AMSB scenario, i.e.\ much less than 125 GeV, while in the  GMSB scenario one has $M_h^{\rm max} \approx $ 122 GeV
(these values are obtained for $\tan\beta \approx 20$). Thus,
clearly, these two scenarios are disfavored if the lightest $h$
particle has indeed a mass in the range 123--127~GeV and $M_S \lsim 3$ TeV. In 
mSUGRA, one obtains $M_h^{\rm max} \! = \! 128$ GeV and, thus, some
parameter space would still survive the $M_h$ constraint.

The upper bound on $M_h$ in these scenarios can be qualitatively understood by considering in each model the allowed values of the trilinear coupling $A_t$, which determines the mixing parameter relative to the SUSY scale, $X_t/M_S$. In GMSB, one has $A_t\approx 0$ at high scales and its magnitude does not significantly increase in the evolution
down to $M_S$; this implies an almost no--mixing
scenario and explains the low value of $M_h^{\rm max}$ in Fig.~\ref{Fig:pMSSM}. In  AMSB,  the predicted  $A_t$ in terms of the Yukawa and gauge couplings is non-zero but the ratio $A_t/M_S$, with $M_S$ determined  from the overall SUSY breaking scale $m_{3/2}$, turns out small, implying again an almost no--mixing scenario.  Finally, in  mSUGRA, since we
have allowed $A_t$ to vary in a wide range as $|A_0|\leq  9$ TeV,  one can get a
large $A_t/M_S$ ratio that leads to a heavier Higgs. However,  one cannot easily obtain $A_t$ values giving maximal mixing  $X_t/M_S \approx \sqrt 6$ and  the higher upper bound on $M_h$ in
the pMSSM  cannot be reached.

In the case of mSUGRA, one can study several interesting special 
cases : the no-scale scenario  with $m_0\! \approx \! A_0 \! \approx \! 0$ \cite{no-scale}, 
the scenario $m_0 \! \approx \! 0$ and $A_0 \! \approx \! -\! \frac14 m_{1/2}$ which
approximately corresponds  to the constrained next-to--MSSM (cNMSSM) \cite{cNMSSM,Djouadi:2008uj},
 $A_0\! \approx\! -m_0$ which corresponds to a very constrained 
MSSM (VCMSSM) \cite{VCMSSM}, and a non--universal Higgs mass model 
(NUHM) \cite{NUHM,NUHM_2} in which the  soft
SUSY--breaking scalar mass terms are  
different for the sfermions and for the
two Higgs  doublet fields. 
In  the ``no--scale'' and   ``approximate cNMSSM'' scenarios, one has respectively $A_0 \approx 0$ for
no--scale and $A_0 \approx -\frac14 m_{1/2}$ at the high scale, leading to weak scale $A_t$ values  that do not allow $M_h$ to be sizable enough.  Thus, only a very small fraction of the parameter space of these two sub--classes of the mSUGRA model survives if one imposes 123 $< M_h <$ 127 GeV, unless their sfermion spectrum is very heavy,  $M_S \gsim 3$ TeV. In the VCMSSM case, the value $M_h \simeq 125$ GeV can be reached as $|A_0|$ can be large for large $m_0$, $A_0 \approx -m_0$, allowing for typical
mixing.

Finally, since the NUHM  is more general than  mSUGRA as we have two more free
parameters, the $[\tan\beta, M_h]$ area shown in  Fig.~\ref{Fig:cMSSM} is larger
than in the universal case. However, since we are in the decoupling regime and the
value of $M_A$ does not matter much (as long as it is larger than a few hundred GeV) and  the key weak--scale parameters entering the determination of $M_h$,
i.e. $\tan \beta, M_S$ and $A_t$ are approximately the same in both models, one
obtains a bound $M_h^{\rm max}$ that is only slightly higher in NUHM compared to mSUGRA. 

Hence, in all these constrained models,  the $M_h$ value provides  a very important constraint. 

\subsubsection{Split and high--scale SUSY models} 

In the preceding discussion, we have assumed  a natural SUSY scenario \cite{NSUSY,NSUSY_2} in which the SUSY--breaking scale is relatively low, $M_S \lsim 3$ TeV. This choice, which is mainly dictated by fine--tuning considerations, can be abandoned if one does not require SUSY to provide a solution to the hierarchy problem.  Very high $M_S$ values can then be considered implying that, except for the lightest $h$ state and possibly some of its Higgs partners, all other MSSM particles are heavy are not accessible at the LHC or at
any foreseen collider. This  argument leads to the so--called split SUSY
scenario \cite{splitSUSY,splitSUSY_2} in which the soft SUSY--breaking mass terms all 
scalars, except for one Higgs doublet, are extremely large, $M_S\! \gg\! 1\;$TeV. In turn,
the common gaugino mass parameter $m_{1/2}$ is left close to the weak scale,  
allowing for gauge coupling unification and a solution
to the dark matter, the two other SUSY virtues. 

Split SUSY models are much more predictive than the usual
pMSSM as only a handful of parameters are needed at low energies~\cite{splitSUSY_2}.
Besides $M_S$ and one Higgs
mass parameter, the basic inputs are the three gaugino masses
$M_{1,2,3}$ (which can be unified at a high scale), the higgsino parameter $\mu$ and $\tan\beta$. The  trilinear couplings
$A_f$, expected to have values close to the weak scale, are much smaller than $M_S$ and play a  negligible role, $A_t/M_S \ll 1$. 

Concerning the Higgs sector, the main feature of split SUSY is that at the 
high scale $M_S$,  the boundary condition on the quartic Higgs coupling  
is determined by SUSY:
\beq
\label{boundlam}
\lambda(M_S) = \frac{1}{4}\left[ g_2^2(M_S)+g_1^{2}(M_S) \right] \,\cos^2 2 \beta~, \eeq 
where the normalization is such that $M_h^2=\lambda v^2$ at tree level. Here, $\tan\beta$ is
not a parameter of the low-energy effective theory as it enters only the boundary
condition above and cannot be interpreted as the ratio of the two Higgs vevs.  

If the scalars are very heavy, they will lead to radiative corrections in the
Higgs sector that are significantly  enhanced by large logarithms, $\log( 
M_S/M_{\rm EWSB})$ where $M_{\rm EWSB} \approx |\mu|, M_{2}$. In order to have 
reliable predictions, one has to properly
decouple the heavy states from the low-energy theory and resum the large
logarithmic corrections; in addition, the radiative corrections due to the
gauginos and the higgsinos  have to be implemented.  Following the early work of
Ref.~\cite{splitSUSY,splitSUSY_2}, a comprehensive study of the split SUSY spectrum has  been
performed in Ref.~\cite{Bernal:2007uv}.
All the features of the model have been implemented in the code {\tt SuSpect}~\cite{Djouadi:2002ze}, on which the analysis of Ref.~\cite{paper1} summarized here is based. 

One can adopt an even more radical attitude than in split SUSY and
assume that the gauginos and higgsinos are also very heavy, with a mass close to
the scale $M_S$; this is the case in the so--called high--scale SUSY model
\cite{high-scale,high-scale_2}.  In this case, one abandons  not only the SUSY solution to the fine-tuning
problem but also  to the dark matter and gauge coupling unification problems.  Nevertheless, there
will still be a trace of SUSY at low energy: the matching of the SUSY and
low--energy theories is indeed encoded in the Higgs quartic coupling  $\lambda$
of eq.~(\ref{boundlam}). Hence, even if broken at very high scales, SUSY
would still lead to a ``light'' Higgs whose mass will give information
on $M_S$ and $\tan\beta$. 

\begin{figure}[!h]
\centering
\includegraphics[height=0.365\textwidth]{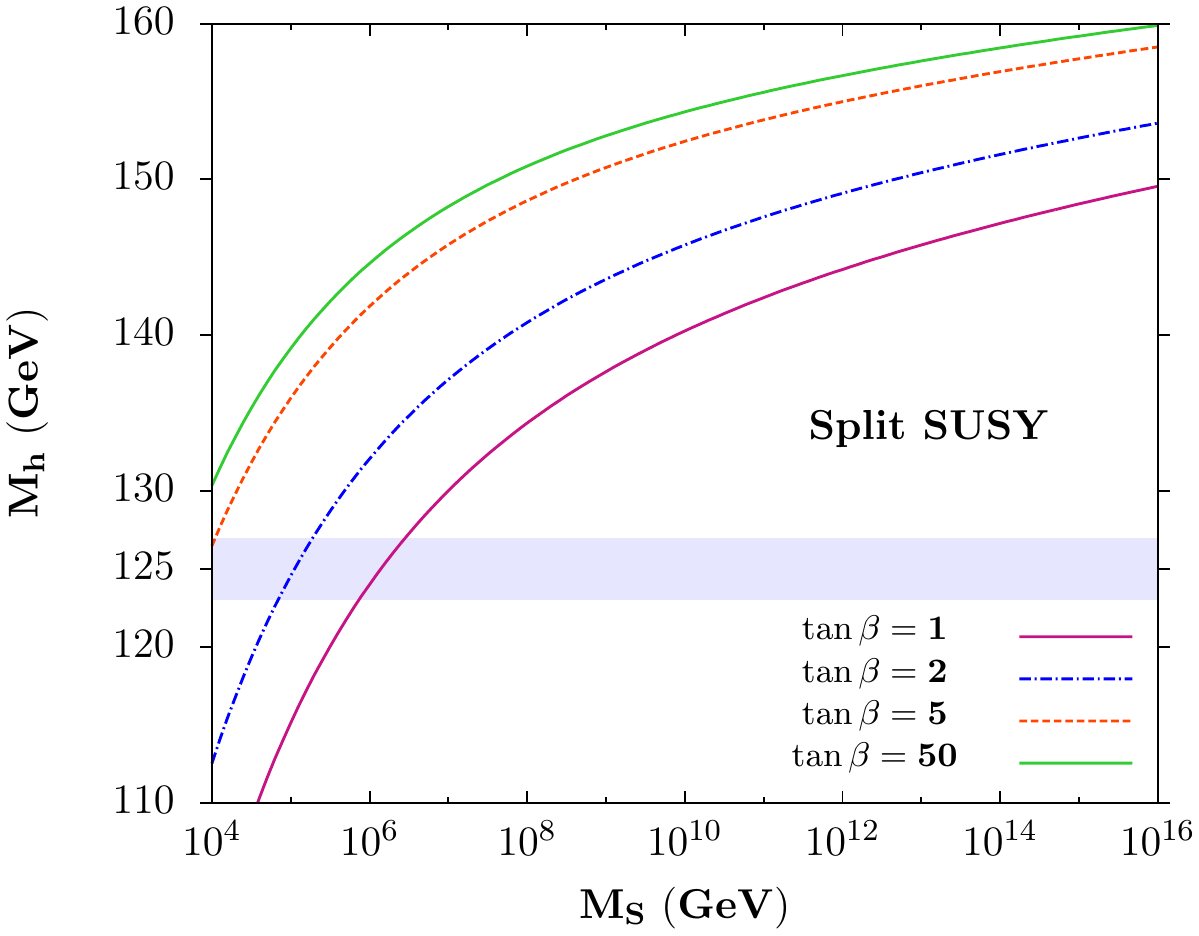}\hspace*{0.025\textwidth}\includegraphics[height=0.365\textwidth]{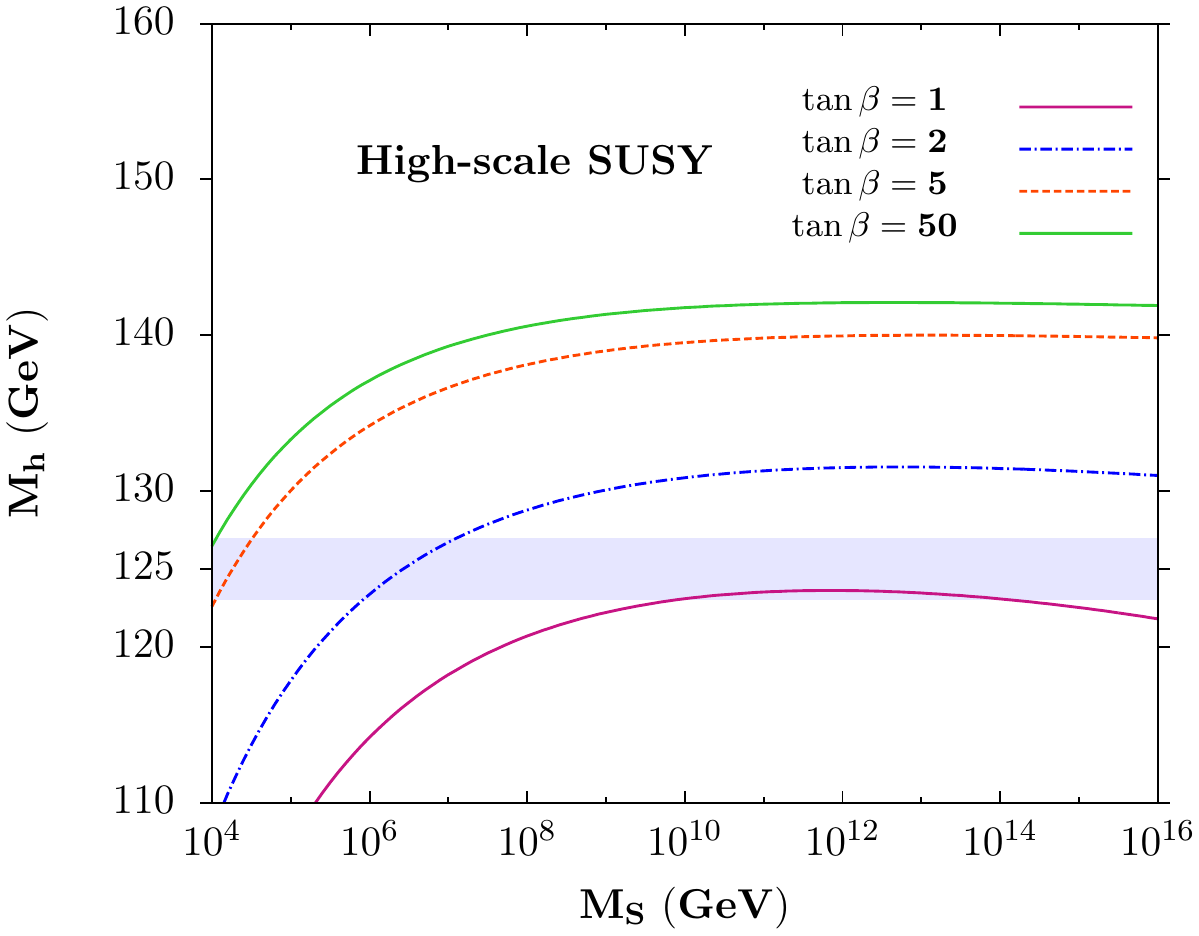}
\vspace*{-2mm}
\caption[]{The value of $h$ boson mass as a function of the scale $M_S$ for 
several values of $\tan\beta=1,2,5,50$ in the split (left) and high--scale 
 (right) SUSY scenarios; from Ref.~\cite{paper1}.}
\label{Fig:hMSSM}
\vspace*{-4mm}
\end{figure}

The treatment of the Higgs sector in this scenario is similar to
that of split SUSY: one simply needs to decouple the gauginos and higgsinos
from the low energy spectrum (in particular remove their contributions to the RG evolution of the gauge and Yukawa couplings and to the radiative corrections to $M_h$) and set their masses to $M_S$~\cite{Okada:1990vk,Ellis:1990nz,Haber:1990aw}. The program {\tt SuSpect} has also been adapted to also cover this $M_{1,2,3} \!  \approx \! |\mu| \! \approx \! M_S$ case. 
Using this code, a scan in the $[\tan\beta, M_S]$ plane  has been performed to 
determine the value of $M_h$ in the
split SUSY and high--scale SUSY scenarios; in the former case,  
$M_{\rm EWSB} \approx \sqrt{|M_2\mu| } \approx 246$ GeV was chosen for the low scale. 
The results are shown in Fig.~\ref{Fig:hMSSM} where $M_h$ is displayed as a 
function of $M_S$ for selected values of $\tan\beta$ in both split (left) 
and high--scale (right) SUSY.

As expected, a maximal $M_h$ is obtained at high $\tan\beta$ and $M_S$
values and, at $M_S \approx 10^{16}$ GeV at which the couplings $g_2$
and $g_1$ approximately unify in the split SUSY scenario, one obtains $M_h
\approx 160$ GeV at  $\tan\beta=50$ (not included here are the uncertainty of about 2 GeV on $M_h$
and stop mixing since $A_t$ is expected to be much smaller than $M_S$, an approximation that might not be valid for $M_S \lsim $ a few TeV). In the
high--scale SUSY scenario, one obtains a value  $M_h\approx 142$ GeV  (with
again an uncertainty of approximately 2 GeV from the top mass) for high
$\tan\beta$ values and at the unification scale $M_S \approx 10^{14}$ GeV  
\cite{high-scale,high-scale_2}. Much smaller $M_h$ values, in the 120 GeV range, can be
obtained for lower scales and $\tan\beta$. 

Hence, the requirement that the Higgs mass is in the range 123 $\lsim M_h \lsim$ 127 GeV
imposes strong constraints on the parameters of these two models. For this
mass range, very large scales are needed for $\tan\beta\approx 1$ in the 
high--scale SUSY scenario, while scales not too far from $M_S\!
\approx \! 10^{4}~{\rm GeV}$ are required at $\tan\beta\! \gg \! 1$ in both the split
and high--scale scenarios. In this case,  SUSY should manifest itself at scales 
much below $M_{\rm GUT}$ if  $M_h\approx 125$ GeV. 

In these high scale scenarios, the Higgs mass parameters were assumed 
to be related to the sfermion mass scale $M_S$ in such a way that
the masses of the heavier MSSM Higgs bosons are also of the order of the
SUSY scale, $M_A  \approx M_S$. However, this needs not be true in general and one can have a NUHM--like scenario where the Higgs masses are decoupled 
from those of the sfermions. If one is primarily concerned with the MSSM Higgs 
sector, a conservative approach would be to allow any value for $M_A$ 
irrespective of $M_S$. This is the quite 
``model--independent'' approach that has been advocated for the hMSSM~\cite{Djouadi:2013vqa,Maiani:2013hud}: 
take $M_A$ as a free parameter of the pMSSM, with values ranging from ${\cal O}( 
100$ GeV) up to ${\cal O}(M_S)$, but make no restriction on $M_S$ which can 
be set to any value, even very high. 


\subsubsection{Implications from the Higgs couplings}

A second very important implication on SUSY comes from the Higgs couplings as measured at the LHC for the observed 125 GeV state. A large number of analyses have been performed in the MSSM and its extensions; a partial list is given in Refs.~\cite{Djouadi:2013qya,paper2,Djouadi:2013uqa,Djouadi:2015jea}. In the following, we comment on three types of such analyses: fits of the signal strengths in simplified scenarios, large scans of the pMSSM parameter space, and fits in the  hMSSM. 

\underline{Fits of the signal strengths in simplified scenarios}. 

As we have seen in section 2.1, the CP--even $h$ and $H$ couplings to gauge bosons and fermions, compared to the SM-Higgs ones,  are  changed by the mixing angles $\beta$ and $\alpha$~\cite{Tome2}. Outside the decoupling regime where they reach unity, the reduced couplings of the $h$ state to third generation $t,b,\tau$  fermions and gauge bosons are
\begin{eqnarray}  
c_V^0  \! = \!  \sin(\beta \!-\! \alpha)  \, , \ \    c_t^0 \!  = \!  
\cos  \alpha/ \sin\beta \, ,  \ \  c_b^0 \!  = \!  -\!
\sin  \alpha/ \cos \beta \, .  \label{Eq:MSSMlaws} 
\end{eqnarray}
Nevertheless,  they depend not only on the inputs $[\tan\beta, M_A]$ that enter the mass matrix of eq.~(\ref{eq:matrix-tree}) but, a priori, also on the SUSY spectrum, as a result of the direct radiative corrections discussed in \S\ref{sec:SUSY-RC}: the $\Delta_b$ correction of eq.~(\ref{Delb}) to the $h b \bar b$ coupling, which grows like $\mu \tan\beta$, and the stop--gluino correction to the $ht\bar t$ coupling, which can be important at low $\tb$ values. The couplings $c_b^0$ and $c_t^0$ are therefore modified by these non--universal corrections and become $c_{b,t}= c_{b,t}^0 \times (1+ \Delta^{\rm SUSY}_{\rm direct})$. The $h$ couplings to $\tau$ leptons and $c$ quarks do not receive these (large) direct corrections and one still has $c_c=c_t^0$ and  $c_\tau= c_b^0$. These couplings appear only in  the branching
ratios for the decays $h \to c\bar c$ and $\tau^+ \tau^-$ which are small  and the direct  corrections should not be too large; one can thus, in a first  approximation,  assume that $c_c=c_t$ and $c_\tau=c_b$. Another caveat concerns invisible Higgs decays, which are assumed to be absent here. 

Hence, because of the direct corrections,  the Higgs couplings cannot be described 
only by $\beta$ and $\alpha$ as in eq.~(\ref{Eq:MSSMlaws}). To characterize 
the particle at the LHC, it was advocated that at least three independent 
couplings should be considered, namely $c_t$, $c_b$ and $c_V=c_V^0$~\cite{Djouadi:2013uqa}. 
One can thus define the effective Lagrangian ($y_{f}=m_{f}/v$ are the fermion Yukawa couplings),     
\begin{equation} 
{\cal L}_h   =   c_V  g_{hWW}  h  W_{\mu}^+ W^{- \mu} +  c_V  g_{hZZ}  h Z_{\mu} Z^{\mu}  - 
\sum_{f=t,b,c,\tau}  c_f y_f  h  \bar f_L  f_R  + \! {\rm h.c.}. \,   
\label{Eq:LagEff}
\end{equation}

\begin{figure}[!h] 
\vspace*{-15mm}
\begin{center}
\begin{tabular}{c}
\includegraphics[width=0.38\textwidth]{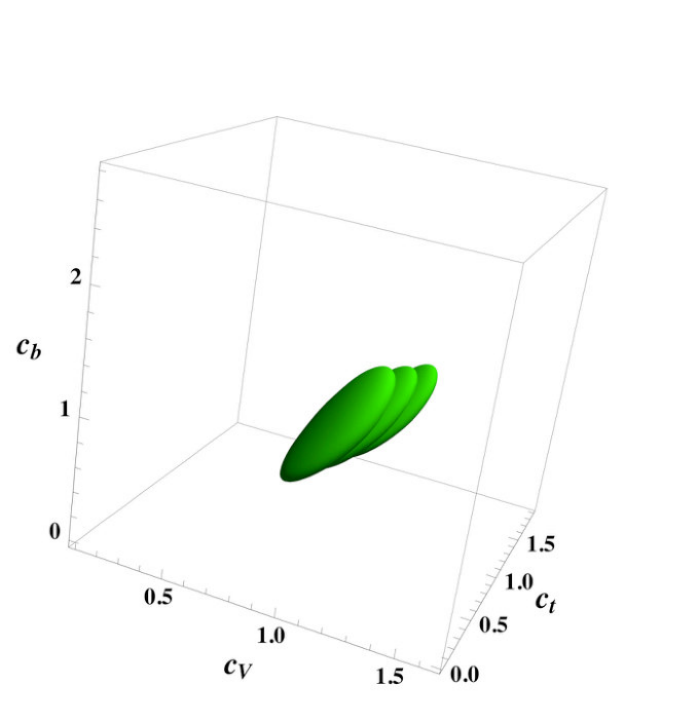}~~~~~
\includegraphics[width=0.37\textwidth]{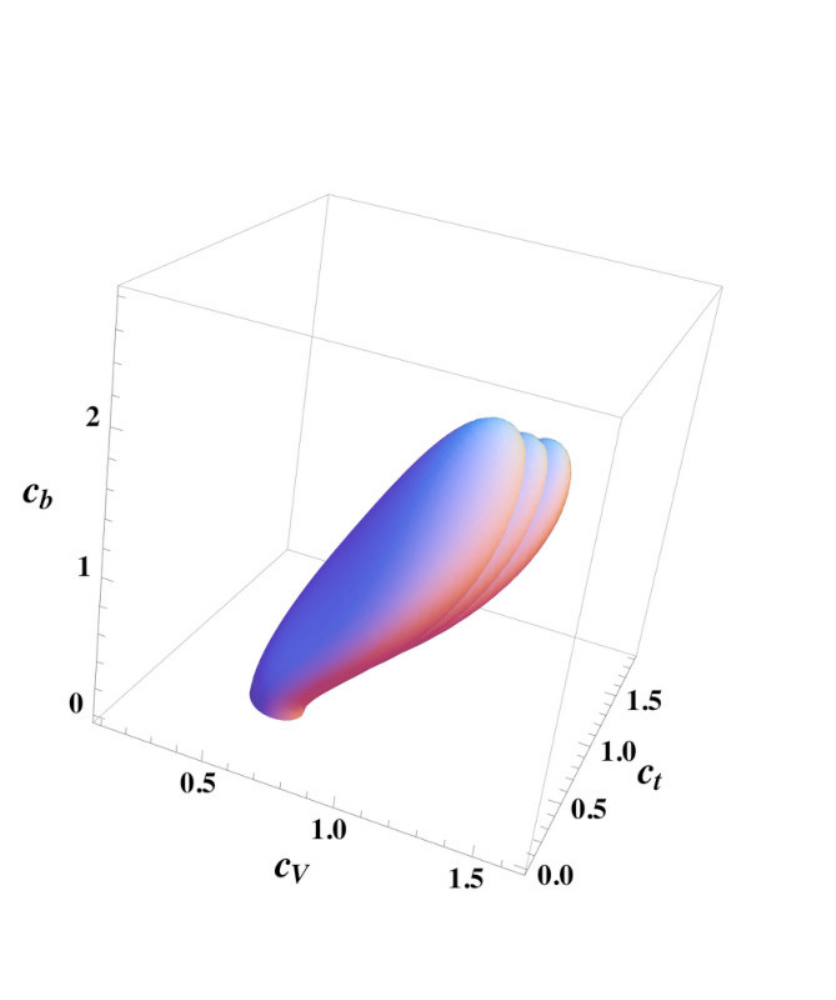}
\end{tabular}
\vspace*{-4mm}
\caption{Best-fit regions at $68\%{\rm CL}$ (left) and  $99\%{\rm CL}$ (right) for the Higgs signal strengths in the three--dimensional space $[c_t,c_b,c_V]$. The three overlapped 
regions are associated to central and two extreme  choices of 
the theoretical prediction for the Higgs signal strengths.}
\label{fig:3D}
\vspace*{-5mm}
\end{center}
\end{figure}

In Ref.~\cite{Djouadi:2013uqa}, a three--dimensional fit of the $h$ couplings was performed 
in the space $[c_t, c_b, c_V]$, assuming  $c_c\!=\!c_t$ and $c_\tau\!=\!c_b$  as discussed 
above and of course the custodial symmetry relation $c_V\!=\!c_W\!= \!c_Z$ which 
holds in supersymmetric models.  The results of this fit are presented in 
Fig.~\ref{fig:3D} for $c_t,c_b,c_V \! \geq \! 0$. The best-fit value for the 
couplings, with  the $\sqrt s=7+$8 TeV ATLAS and CMS data turns out to be   
$c_t=0.89, ~ c_b=1.01$ and $c_V=1.02$.

\begin{figure}[!h]
\begin{center}
\hspace*{-5mm}
\begin{tabular}{ccc}
\includegraphics[width=0.32\textwidth,height=5cm]{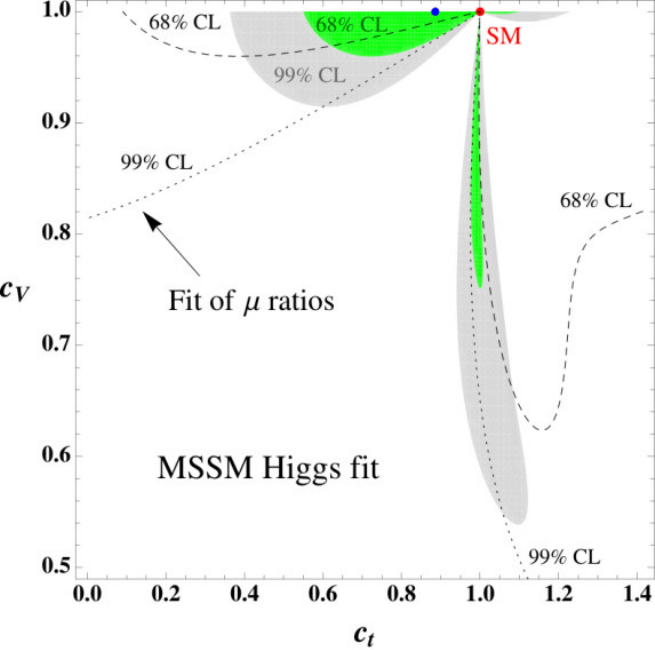} \hspace*{-2mm} &\!
\includegraphics[width=0.32\textwidth,height=5cm]{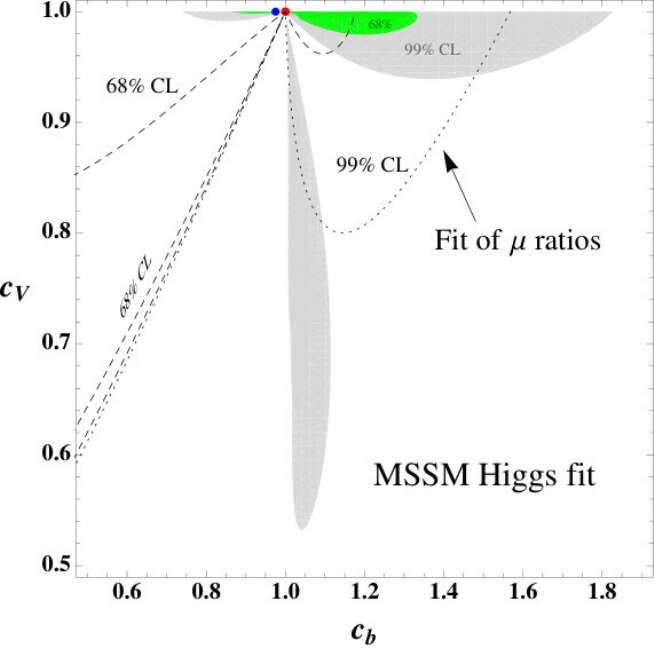} \hspace*{-2mm} &\!
\includegraphics[width=0.31\textwidth,height=5cm]{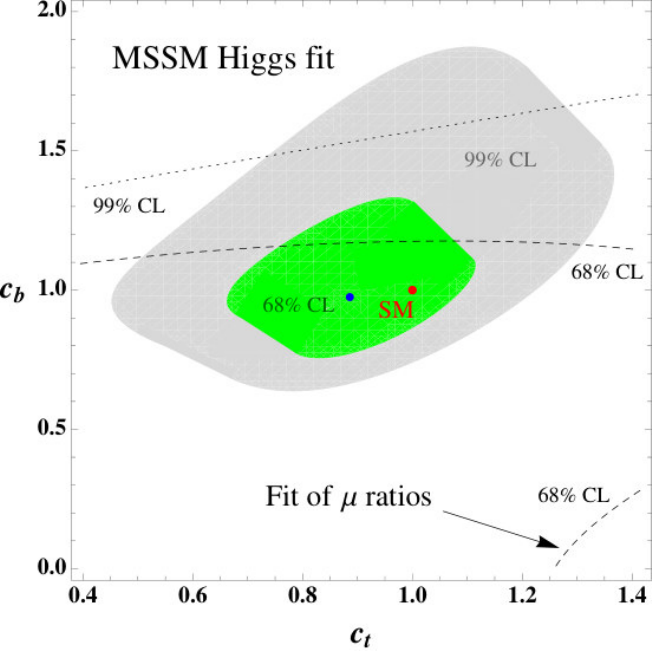}
\end{tabular}
\vspace*{-3mm} 
\caption{Best-fit regions at $68\%{\rm CL}$ (green) and  $99\%{\rm
CL}$ (light gray) for the Higgs signal strengths in the  planes $[c_t,c_V]$
(left), $[c_b,c_V]$ (center) and $[c_t,c_b]$ (right).  The theoretical 
uncertainty on the Higgs signal strengths is taken into account as  a bias. The
best-fit contours at $68\%{\rm CL}$ (dashed) and $99\%{\rm CL}$ (dotted)
from the fit of signal strength ratios  are superimposed as well. The SM points are indicated in 
red and the best-fit points in blue.}
\label{fig:2D}
\end{center}
\vspace*{-6mm}
\end{figure}

In scenarios where the direct corrections are not quantitatively significant, one can use the MSSM  basic relations to reduce the number of effective parameters down to two. This allows one to perform two--parameter fits, e.g. in the planes $[c_V,c_t]$, $[c_V,c_b]$ and $[c_t,c_b]$. An example of such a fit of the signal strengths and their ratios in two dimensions is shown in Fig.~\ref{fig:2D}~\cite{Djouadi:2013uqa}. One can see that, e.g. in  $[c_t,c_b]$, the best-fit point is located at $c_t=0.88$ and $c_b=0.97$, while $c_V 
\simeq 1$, again very close to the decoupling limit.\vspace*{-1mm}



\underline{Scans of the pMSSM parameter space}.\vspace*{-1mm} 

One can also study the interplay between the measurements of the Higgs properties and the results of the unsuccessful direct SUSY searches at the LHC. Many such analyses have been performed~\cite{paper2,Rizzo,Kraml} and we briefly comment on the one of Refs.~\cite{Arbey,Mahmoudi:2020ICHEP}, for illustration. Random scans of the pMSSM 19 parameters  have been performed, with the SUSY and Higgs particle spectra generated with the program {\tt SuSpect}~\cite{Djouadi:2002ze}. Only the parameter points where the lightest SUSY particle is a neutralino (assuming $R$--parity conservation, it can then be a DM candidate) and the lighter Higgs boson has a mass of $125 \pm 3$ GeV, the error accounting for the theoretical uncertainty in the calculation, are kept. 

To assess the constraints from the SUSY searches at the LHC, events have been generated with the program {\tt PYTHIA}~\cite{Sjostrand:2014zea} and the detector response was simulated with {\tt Delphes}~\cite{deFavereau:2013fsa}, in order to obtain the constraints from the ATLAS and CMS searches for superparticles and monojets with 36 fb$^{-1}$ of data~\cite{Ventura:2017itv}. For the Higgs measurements, to be rather conservative and general, 6 independent effective Higgs couplings have been considered, those to the photons $\kappa_\gamma$, gluons $\kappa_g$, vector bosons $\kappa_V$, top quarks $\kappa_t$, bottom quarks $\kappa_b$ and tau leptons $\kappa_\tau$. The ATLAS and CMS measurements of the Higgs couplings at 7+8 TeV~\cite{ATLAS:2016neq} and 13 TeV~\cite{Brandstetter:2018eju} have been combined, and to check if a point is consistent with these measurements,  a $\chi^2$ test was used and  only points in agreement at 95\%CL were kept.  

\begin{figure}[h!]
\begin{center}
\vspace*{-3mm}
\includegraphics[width=.34\textwidth]{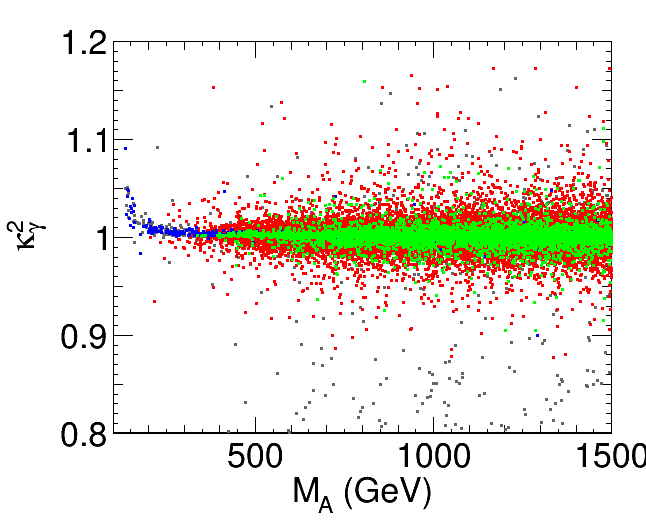}\includegraphics[width=.34\textwidth]{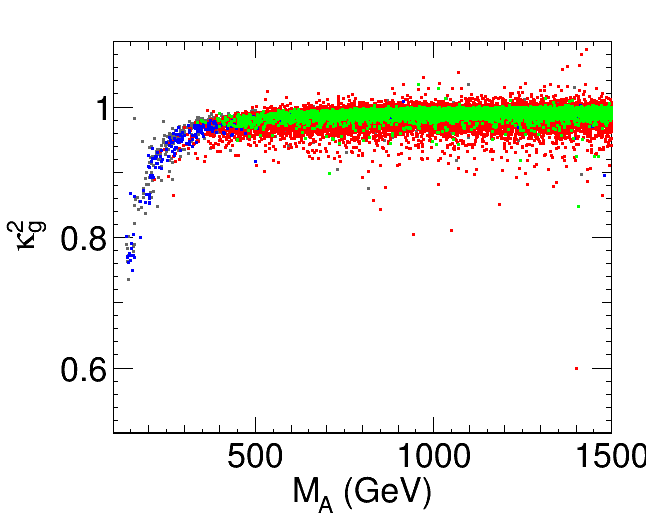}\includegraphics[width=.34\textwidth]{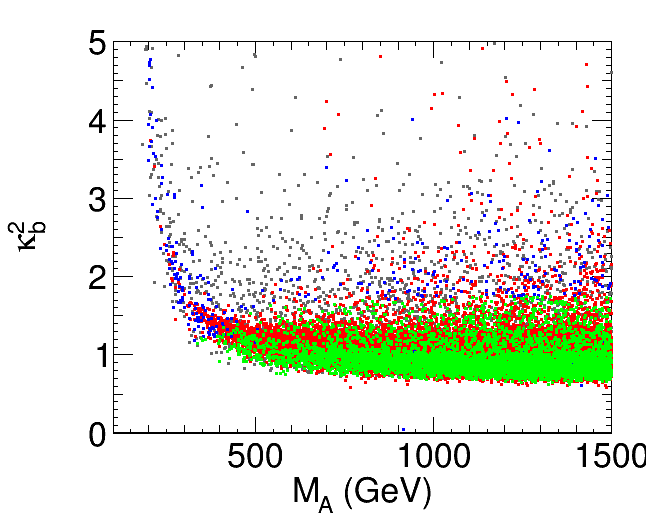}
\end{center}
\vspace*{-2mm}
\caption{Distributions of the squared light scalar Higgs couplings to photons (left), gluons (center) and bottoms (right), as a function of $M_{A}$ in the pMSSM. The gray points correspond to all points with $M_h\sim125$ GeV, the red ones pass in addition the LEP constraints, the blue points are also consistent with LHC SUSY direct searches and the green points are compatible with Higgs coupling measurements.\label{figcoups}}
\vspace*{-2mm}
\end{figure}

In Fig.~\ref{figcoups}, we present the results for the photon, gluon and bottom squared coupling distributions as a function of $M_{A}$ when different sets of constraints are applied. All the shown couplings are sensitive to the mass $M_A$, in addition to other SUSY parameters which modify the couplings at the loop level. In particular, the photon and gluon couplings are sensitive to the stop quark masses, while the bottom coupling is modified by the $\Delta_b$ corrections \cite{Tome2}. One sees that, already at that stage of the LHC searches (Run~I and early Run~II), the combination of the direct searches and the Higgs measurements strongly restricted the coupling values to be close to one. Since the different couplings are related to the SUSY particle masses, these results can also be used to obtain constraints on the pMSSM parameters.

The same analysis also used the constraints from the direct searches for the heavy Higgs bosons, to be discussed in \S\ref{sec:SUSY-LHC}, to further constrain the model.

\begin{figure}[h!]
\begin{center}
\hspace*{-0.5cm}
\mbox{
\includegraphics[width=.35\textwidth]{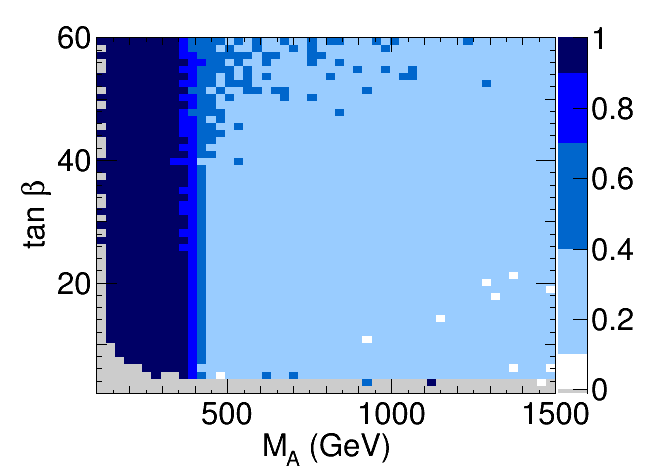}\hspace*{-2mm}
\includegraphics[width=.35\textwidth]{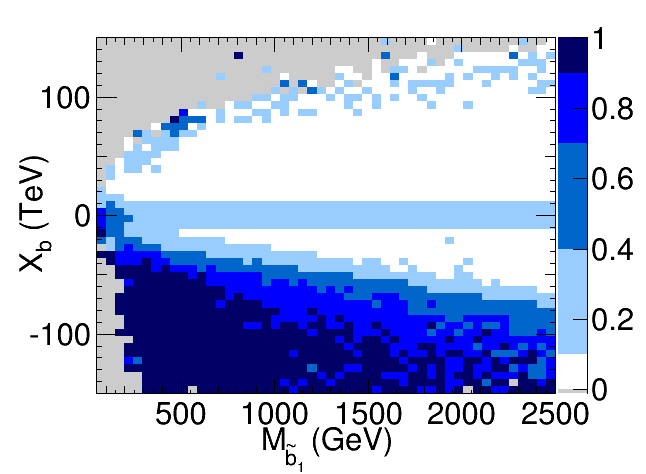}\hspace*{-2mm}
\includegraphics[width=.35\textwidth]{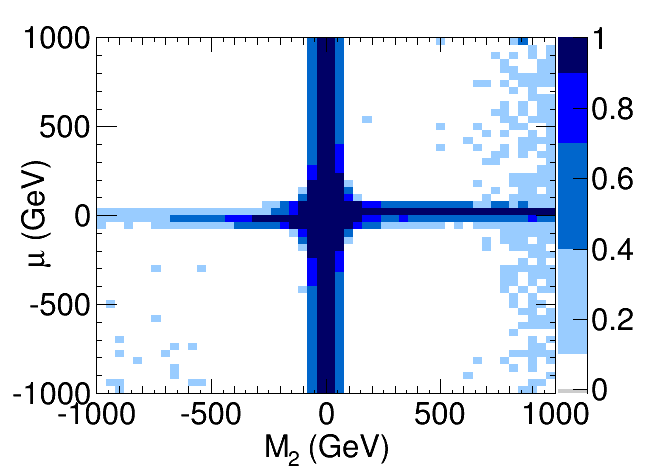}
}
\vspace*{-8mm}
\caption{Fraction of points of the pMSSM parameter space excluded in a large scan by the observed Higgs signal strengths as well as direct SUSY searches in the $[M_A,\tan\beta]$ (left), $[M_{\tilde{b}_1},X_b]$ (center) and $[M_2,\mu]$ (right) parameter planes; from Ref.~\cite{Arbey}.}
\label{figheavy}
\end{center}
\vspace*{-4mm}
\end{figure}

In practice, the largest excluded parts of the pMSSM parameter space are found in the following parameter planes: $i)$ the obvious $[\tan\beta,M_A]$ plane, with values $M_A \lsim 500$ GeV and too high values of $\tan\beta$ being excluded; $ii)$ $[m_{\tilde{b}_1},X_b=A_b-\mu \tan\beta]$, the parameters that enter the $\Delta_b$ corrections; $iii)$ $[M_2,\mu]$, which controls the gaugino--higgsino sector that enters the electroweak corrections. The fractions of points excluded by the Higgs coupling measurements in these three planes are shown in Fig.~\ref{figheavy}. As can be seen, significant areas of the parameter space were already excluded at the beginning of Run~II. 

\underline{Fits in the hMSSM}. 

\begin{figure}[!h]
\centering
\includegraphics[height=0.45\textwidth]{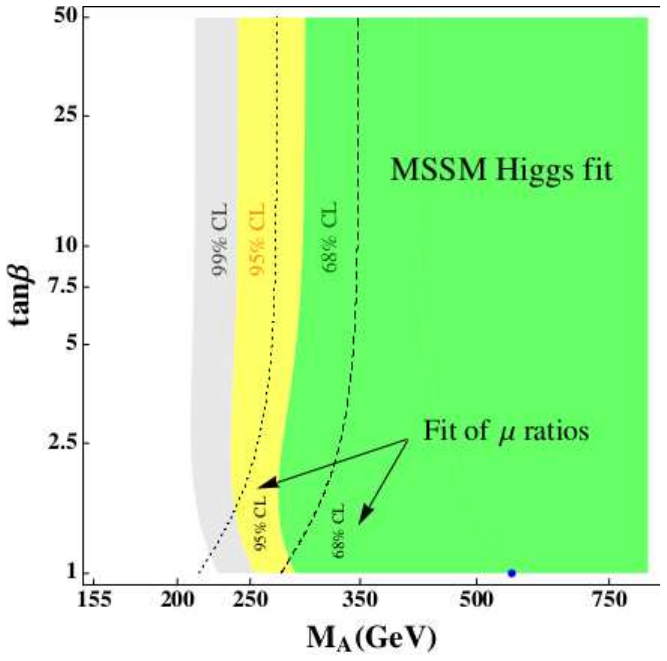}\hspace*{5mm}\includegraphics[height=0.45\textwidth]{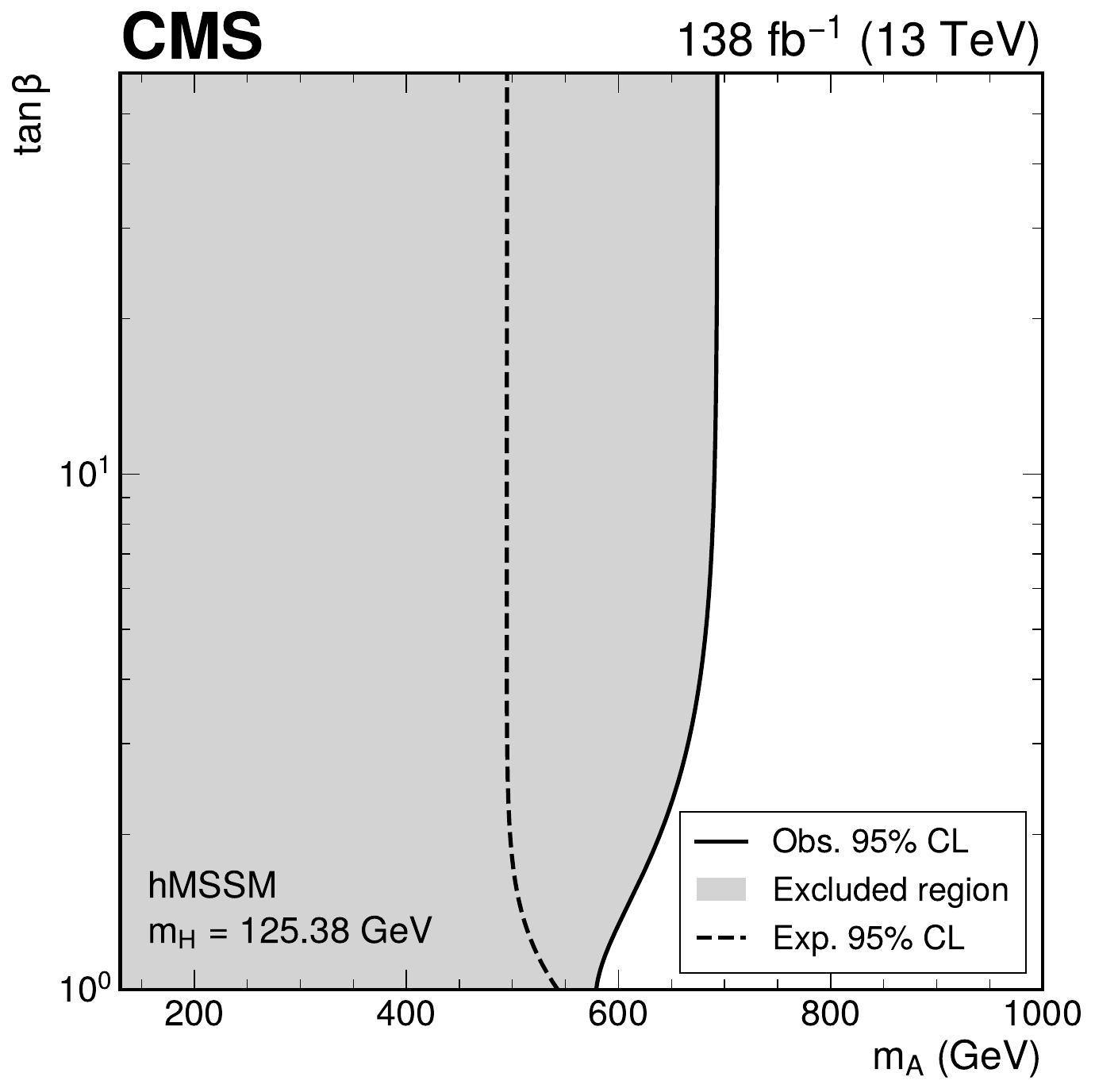}
\vspace*{-1mm}
\caption{Left: best--fit regions for the signal strengths and their ratios in the plane $[\tan \beta, M_A]$ of the hMSSM with the Run~I data; the best--fit point is in blue~\cite{Djouadi:2013uqa}. Right: the region of the hMSSM $[M_A,\tan\beta]$ plane excluded at 95\%CL by the CMS combination of the Higgs measurements with the full Run~II data (observed: gray area and solid line; expected: dashed line)~\cite{CMScomb2026}.}
\label{fig:Fits-all}
\vspace*{-2mm}
\end{figure}

With the input $M_h \! \approx 125$ GeV, one can use the simple hMSSM expressions for the angle $ \alpha$, make a fit of the signal strengths and plot the results in the plane $[\tan \beta,  M_A]$. This is shown in Fig.~\ref{fig:Fits-all} (left) where the 68\%, 95\% and 99\%CL contours from the signal strengths measured in Run~I (7+8 TeV data) and their ratios are displayed when  the theory uncertainty is taken as a bias. Using the ratios of some measurements then significantly  improves  the fits as this error cancels in the ratios~\cite{Djouadi:2012rh}.  At the time of the analysis,  the best-fit point when the latter uncertainty was set to zero, was obtained  for the  values $\tan\beta\! \approx \! 1$  and $M_A \! \approx \! 557 \; {\rm GeV}$,   which implies
for the other parameters using $M_h\!=\!125$~GeV: $M_H\!=\! 580\;$GeV, $M_{H^\pm}\!=\! 563\;$GeV and $ \alpha=-0.837~{\rm rad}$ which leads to 
$\cos (\beta\!-\!\alpha) \simeq \! -0.05$. Such a point with $\tb\approx 1$ implies
an extremely large  value of the SUSY scale, $M_S = {\cal O}(100)$ TeV, for
$M_h\approx 125$ GeV.  One should note, however, that the $\chi^2$ value is relatively
stable all over the $1\sigma$ region.
Hence, larger values of $\tb$ (and lower values of $M_A$) could also
be accommodated reasonably well by the fit, allowing for not too
large $M_S$ values. In all cases, however, one has $M_A\! \gsim\! 200$ GeV.

This early but pioneering study was later turned into realistic and complete analyses by the ATLAS and CMS collaborations, which used their own measurements of the various signal strengths, taking into account all the relevant correlations, to perform global fits. Such an analysis has recently been updated by CMS using the full Run~II data set of 138 fb$^{-1}$~\cite{CMScomb2026}. The outcome is shown in the right--hand side of Fig.~\ref{fig:Fits-all}, where the region of the $[\tan \beta, M_A]$ plane excluded at 95\%CL is displayed together with the expected limit; the observed limit is significantly stronger than the expected one. As can be seen, for $\tan\beta \gsim 5$, the entire region with $M_A \lsim 700$ GeV is excluded by the fit. The constraint is slightly less stringent at lower $\tan\beta$ and, for the value $\tan\beta=\!1\!$, only the region $M_A \! \lsim \! 580$ GeV is excluded.

\subsection{Higgs phenomenology at the LHC}

\subsubsection{Decays of the heavier Higgs bosons}
\label{sec:2.2.2}

We come now to the collider phenomenology of the MSSM scalars and, in particular, that of the heavier states since the lightest $h$ boson behaves essentially  like the SM Higgs boson discussed in chapter~\ref{chap:1}, and start with their decay modes.  

\underline{The decay modes compared to the SM Higgs case}. 
 
The neutral Higgs bosons, either the scalar or CP-even $H$ or the pseudoscalar or CP--odd $A$ state, that we denote collectively by $\Phi=A/H$, will decay most of the time into fermions  pairs with  a partial decay  width at LO 
given by \cite{Resnick:1973vg,Ellis:1975ap}
\beq
\Gamma(\Phi \to f \bar{f} ) = N_c^f G_F m_f^2/ (4\sqrt{2} \pi ) \times 
\, g_{\Phi ff}^2 \, M_{\Phi} \, \beta^{p}_f \, , 
\eeq
where $g_{\Phi ff}$ is the Higgs coupling normalized to the SM value and the power in the velocity $\beta_f=(1-4m_f^2/M_{\Phi}^2)^{1/2}$ is $p =3\,(1)$ for the CP--even (CP--odd) Higgs boson. Again for quarks, one has to take into account large QCD corrections, part of which can be mapped into the running quark masses. For light quarks the main corrections are the same in the CP-even and CP-odd Higgs cases as we are in the chiral limit $M_\Phi \gg m_q$, but they are different in the case of some higher order and  the electroweak corrections; see Ref.~~\cite{Steinhauser:2002rq,Djouadi:1995gt} for instance. In the case of the heavy top quarks, mass effects have to be included when considering the NLO QCD radiative corrections to the decays $\Phi \to t\bar t$ above the $M_\Phi\! = \! 2m_t$ threshold; they can be found in
Ref.~\cite{Djouadi:1994gf}. Slightly below the $M_\Phi\! = \! 2m_t$ threshold, the possibility of the off mass--shell $\Phi \to tt^* \to tbW$ decays is present but the impact is in general small. 

For the charged Higgs boson, its main decay mode is into  $\tau\nu$ or $tb$ pairs and the decay widths at LO, are given, in the case of the leptonic decays with a massless neutrino, by
\begin{equation}
\Gamma (H^{+} \to  \ell^+ \nu_\ell ) = \frac{G_\mu M_{H^\pm}}{4\sqrt{2}\pi}
m_\ell^2 {\rm tan}^2 \beta \left( 1-\frac{m_\ell^2}{M_{H^\pm}^2} \right)^3 \, , 
\end{equation}
and in the case of decays into quarks, keeping the masses non-zero, by
\begin{eqnarray}
\Gamma (H^+\rightarrow u\bar{d}) = \frac{3 G_F M_{H^\pm}}{4\sqrt{2}\pi} |V_{ud}|^2 \,
\, \lambda^{1/2}  \bigg[ & \big( 1- \frac{m_u^2}{M_{H^\pm}^2} -\frac{m_d^2}{M_{H^\pm}^2} \big) \left( {m_u^2}
\cot^2 \beta +m_d^2 {\rm tan}^2 \beta \right) \nonumber \\
& -4m_u m_d \frac{m_u m_d}{M_{H^\pm}^2} \bigg], ~~
\end{eqnarray}
where $\mu_i=m_i^2/M_{H^\pm}^2$, $\lambda=(1-\mu_u-\mu_d)^2-4\mu_u\mu_d\,$ and $V_{ud}$ 
the CKM matrix element. In the limit of a heavy $H^\pm$ boson, one can ignore the fermion masses and the widths will be simply
\bea
\Gamma(H^- \to \tau \nu ) &=& G_F M_{H^\pm}/ (4\sqrt{2} \pi ) \times 
\, m_\tau^2 \, g_{H^\pm \tau\nu}^2 \,  \ , \nonumber \\
\Gamma(H^- \to b\bar t) &=& 3 G_F M_{H^\pm}/ (4\sqrt{2} \pi ) \times 
\, [ m_t^2 g_{A tt}^2 + m_b^2 g_{A tt}^2 ] . 
\label{H+-ff}
\eea
Again, the higher order corrections, in particular the QCD corrections in the massive quark case,  can be found in Refs.~\cite{Djouadi:1994gf,Tome2}.

For masses above the $2M_V$ thresholds, which is usually the case, the $H$ boson will decay into $W$ and $Z$ bosons pairs but the partial width is suppressed by the coupling $g_{HVV}$ \cite{Barger:1993wt}
\beq
\Gamma (H \! \to \! VV) \!=\! \frac{G_F M_{H}^3}{16 \sqrt{2} \pi} g_{HVV}^2 \delta_V
\sqrt{1-4x} (1-4x +12x^2). 
\eeq
As in the SM Higgs case, $x= {M_V^2}/{M_{\Phi}^2}$ and $\delta_{W}\!=\!2, \delta_Z \!=\!1$. Below the $2M_V$ threshold, a possibility that is now ruled out, one of the gauge bosons can be off-shell and the width is given in section 1.1.2.  In the case of the CP--odd $A$ state, the coupling $g_{AVV}=0$ and thus, no decays into massive gauge bosons occur at tree--level. 

We then have the loop induced Higgs decays into $gg$ and $\gamma \gamma$ final states. The former decay includes only quark loops as in the SM (the contributions of squarks will be discussed later), while in the photonic case, in addition to the usual fermion and $W$ loops, we have an additional contribution from the charged Higgs boson. The partial decay widths are 
~\cite{Ellis:1975ap} 
\begin{eqnarray}
\Gamma(\Phi  \to gg) & = &  \frac{G_F \alpha_s^2 M_\Phi^3} {64\sqrt{2}\pi^3} \big| \sum_Q  g_{\Phi QQ} A_{1/2}^\Phi  (\tau_Q)  \big|^2 \, , \\
\Gamma (\Phi \to \gamma\gamma) &=& \frac{G_F \alpha^2  M_{\Phi}^{3}}
{128 \sqrt{2} \pi^{3}} \big| \sum_{f} N_{c}^f e_f^2 g_{\Phi ff} A_{1/2}^\Phi (\tau_f) 
+ A^\Phi_1(\tau_W) + \frac{M_W^2}{2c_W^2 M_{H^\pm}^2 } g_{\Phi H^+H^-} A^\Phi_0(\tau_{H^\pm}) \big|^2 \, . \ \ 
 \nonumber
\end{eqnarray}
The form factors  $A_{1/2}^\Phi (\tau_F)$ for the loop contributions of a fermion $F$ with a mass $\tau_F =M_\Phi^2/4m_F^2$ in the scalar and pseudoscalar cases are  given by \cite{Gunion:1989we}
\begin{eqnarray}
A_{1/2}^{H}(\tau)  =  2 \left[  \tau_{F} +( \tau_{F} -1) f(\tau_{F})\right]  \tau_{F}^{-2} \, , \quad
A_{1/2}^{A}  (\tau_F)  = 2 \tau_{F}^{-1} f(\tau_{F}) \, ,
\label{eq:ASAP}
\end{eqnarray}
with the function $f(\tau)$ given in section 1.1.2. There are no form factors $A^A_1$ and $A^A_0$ in the CP-odd case while for $H$,  $A_1^H$ was given before and $A_0^H (\tau) =  - \tau^{-2} [  \tau - f(\tau)]$. 

For the other loop decay, $\Phi \to \gamma Z$, the rather involved decay amplitudes have been discussed  in the SM Higgs case and given Ref.~\cite{Cahn:1978nz}. One simply needs to ponder the expressions with the $g_{\Phi ff}$ (and the corresponding form factor $A_{1/2}^{H,A}$) and $g_{\Phi WW}$  (as $g_{AWW}=0$, there is no $W$ contribution in the case of $A \to Z\gamma$ decays) couplings.   

As in the SM Higgs case, the radiative corrections are rather small in the $\Phi \to \gamma\gamma$ and $\Phi \to \gamma Z$ cases but are large in $\Phi \to gg $.  The QCD corrections are different in the case of the top quark loop when $M_\Phi \lsim 2m_t$ (but numerically of the same size)  but for $M_\Phi \gg m_t, m_b$,  they are moderate and known only at NLO; see \S I.2.4 for a detailed account.  

Finally, two non-standard decays should be considered.  The most common is the decay of a heavy Higgs into a lighter one and a massive gauge boson, $\Phi \to \varphi V$. In the MSSM, the most likely possibility occurs when the final state is the lighter $h$ and two such decays are prominent outside the decoupling regime:  $
A \to hZ$ and $H^\pm \to h W^\pm$; all other decays, such as $H/A \to H^\pm W^\mp, H^\pm \to H/A + W^\pm, H/A \to A/H+Z$, are disfavored if $M_H \approx M_A \approx M_{H^\pm}$. When kinematically possible, the partial two-body decay widths read \cite{Gunion:1989we}
\begin{eqnarray}
\Gamma(\Phi \to \varphi  V) = \frac{G_F M_V^2}{8\sqrt{2} \pi} \, g_{\Phi 
\varphi V}^2 \, \lambda^{1/2}(M_V^2,M_\varphi^2;M_\Phi^2) \, \lambda(M_\Phi^2,
M_\varphi^2;M_V^2) \, , 
\end{eqnarray}
with $\lambda(x,y;z)=(1-x/z-y/z)^2-4xy/z^2$ the usual two--body phase space function. $g_{\Phi \varphi V}$ is the reduced coupling given by $\cos(\beta-\alpha)$ in the $AhZ$ or $H^\pm hW^\mp$ cases and thus vanishes in the decoupling limit. In the case of heavy-to-heavy Higgs decays the coupling is large, $\sin(\beta-\alpha) \approx 1$,  but the modes are phase-space suppressed.  

The other possibility to be considered is heavy Higgs decays into a pair of lighter Higgs states whose  partial decay widths are given by
\cite{Gunion:1989we,Tome1}
\begin{eqnarray}
\Gamma(H \to \varphi \varphi) = \frac{G_F}{16\sqrt{2} \pi} \frac{M_Z^4}{M_H}
\left(1-4\frac{M_\varphi^2}{M_H^2} \right)^{1/2} \lambda_{H\varphi \varphi}^2 \, , 
\end{eqnarray}
with $\lambda_{H\varphi \varphi}$ being a reduced  triple Higgs coupling in units of $g_{HHH}^{\rm SM}$. 
Because in the scenarios that we are discussing, the $H,A$ and $H^\pm$ masses are comparable, 
the only of such decays possible is $H \to hh$. All the others occur only at the three-body level, with one Higgs boson being off-shell and decaying into light fermions, and are thus strongly suppressed. In fact, even for  the $H\to hh$ mode,  the decay is important only in a small area of the parameter space as the $g_{Hhh}$ coupling is tiny in general.


\underline{The decays of the neutral and charged Higgs  bosons in the various $\tan\beta$ regimes}. 

\begin{figure}[!h]
\vspace*{-1mm}
\centerline{
\includegraphics[scale=0.3]{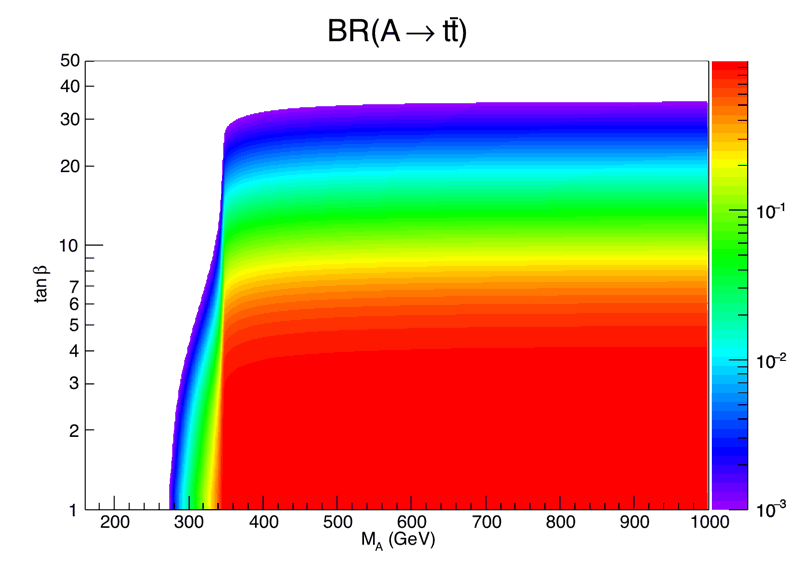}\includegraphics[scale=0.3]{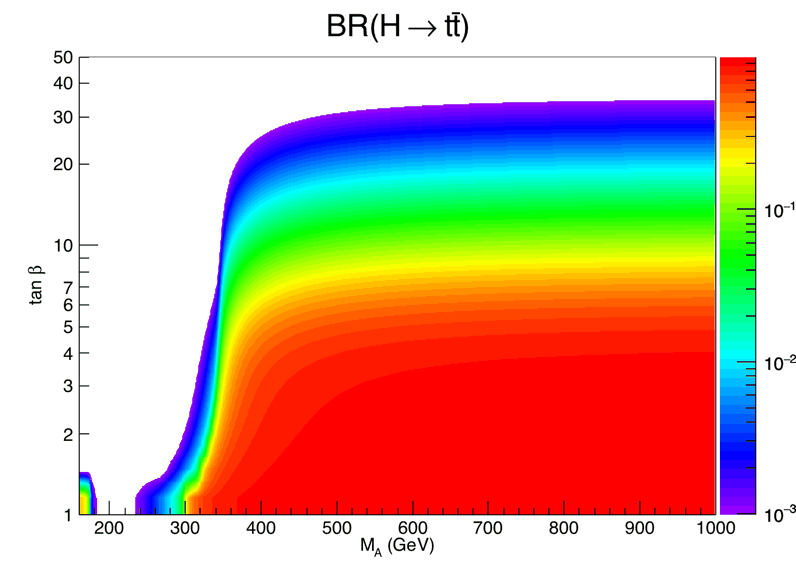} }
\centerline{
\includegraphics[scale=0.3]{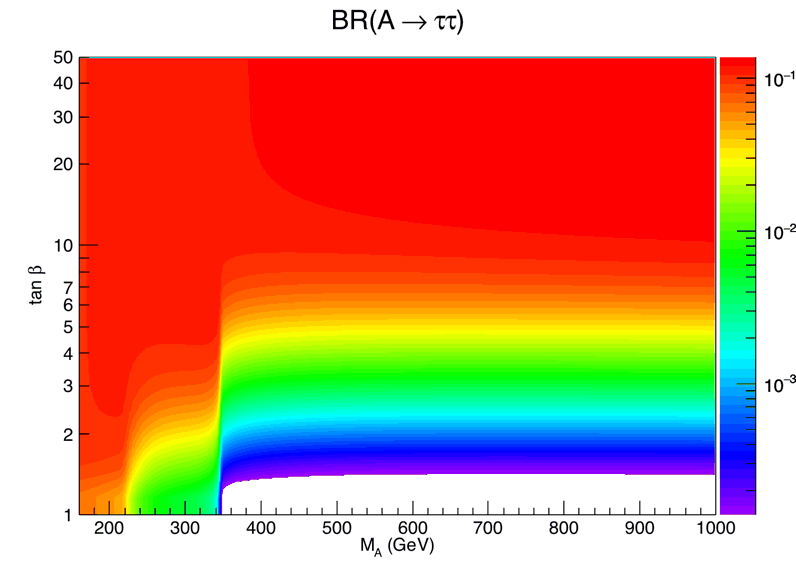}\includegraphics[scale=0.3]{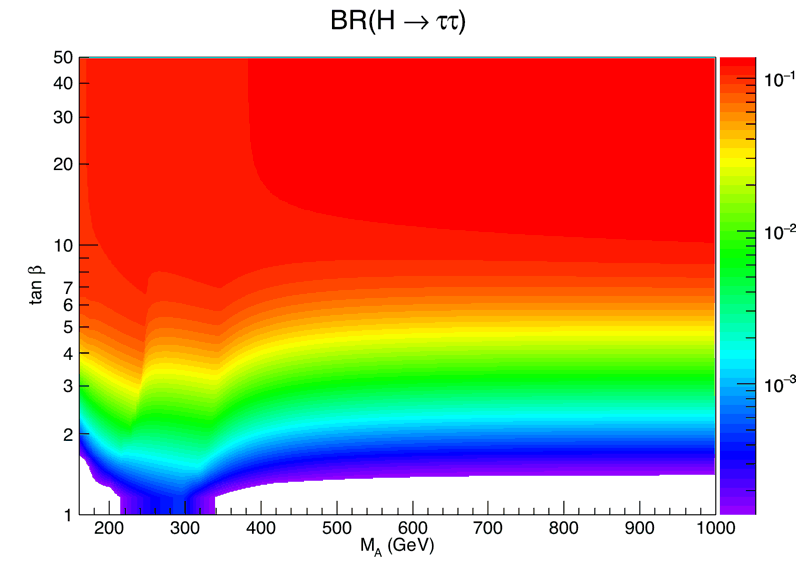} }
\vspace*{-1mm}
\caption{The $\Phi \rightarrow t \bar t, \Phi \to \tau\tau$ branching  ratios of the  heavier MSSM Higgs bosons $\Phi=A$ (left) and $\Phi=H$ (right) in the $[\tan\beta,M_{A}]$ plane~\cite{Djouadi:2019cbm}.}
\label{Decay-rates-MSSM}
\vspace*{-1mm}
\end{figure}

The phenomenology of these decays crucially depends on the parameter $\tan\beta$~\cite{Djouadi:1995gv,Tome2}. The pattern for the heavier neutral $\Phi=H,A$  with $M_H \approx M_A$, is summarized in Fig. \ref{Decay-rates-MSSM} where the branching ratios for decays into top quarks and $\tau$ lepton pairs,  $\Phi \rightarrow t \bar t$ and $\Phi \to \tau\tau$, as well as the total decay widths $\Gamma_\Phi$ are displayed in the plane [$M_A, \tan\beta]$.  The color coding is given in the right-hand side of the figures.   
 
At high values, $\tb \gsim 10$, the couplings of the neutral $\Phi=H,A$ and charged  $H^\pm$
bosons to top quarks,  $\propto 1/\tb$, are strongly suppressed while those to
bottom quarks, $\propto \tb$, are enhanced. The  neutral states will then decay
almost exclusively into  $b\bar b$ and  $\tau^+\tau^-$ pairs,  with branching
ratios BR$(\Phi \to b \bar b) \approx 90\%$ and BR$(\Phi \to \tau \tau) \approx 
10\%$ as a result of the color factor  and the mass hierarchy $m_\tau/\bar m_b$,
since on has $m_\tau= 1.78$ GeV and $\bar m_b \simeq 3$ GeV for the
$\overline{\rm MS}$ $b$--mass at the scale of the Higgs masses. All other $H/A$
decays are  strongly suppressed, including those into $t\bar t$ pairs despite of
the large top quark mass value.  Similarly, the charged Higgs boson will decay
into $t\bar b$ and $\tau \nu$  final states with branching ratios of 90\% and
10\% respectively; all other decays are suppressed by phase-space  
or by mixing.  

The situation is drastically different at low values of $\tb$, say $\tb \lsim
3$.  When the $H,A,H^\pm$ states are heavy enough to be allowed by kinematics to decay into top quarks, namely $M_H\! \approx \! M_A   \! \gsim \! 2m_t$ and
$M_{H^\pm} \gsim m_t$, the modes $\Phi \to t\bar t$ and $H^+ \to tb$ become
almost exclusive and have branching ratios close to one. At intermediate values,
$3 \lsim \tb \lsim  10$,  the suppression of the $\Phi tt$ coupling starts to be
effective while the $\Phi bb$ coupling is not yet strongly enhanced, resulting
into a competition between the $b\bar b$ and $t \bar t$ decay channels. 

\begin{figure}[!h]
\vspace*{-.1cm}
\mbox{
\hspace*{-1mm}
\includegraphics[width=5.5cm,height=5.8cm]{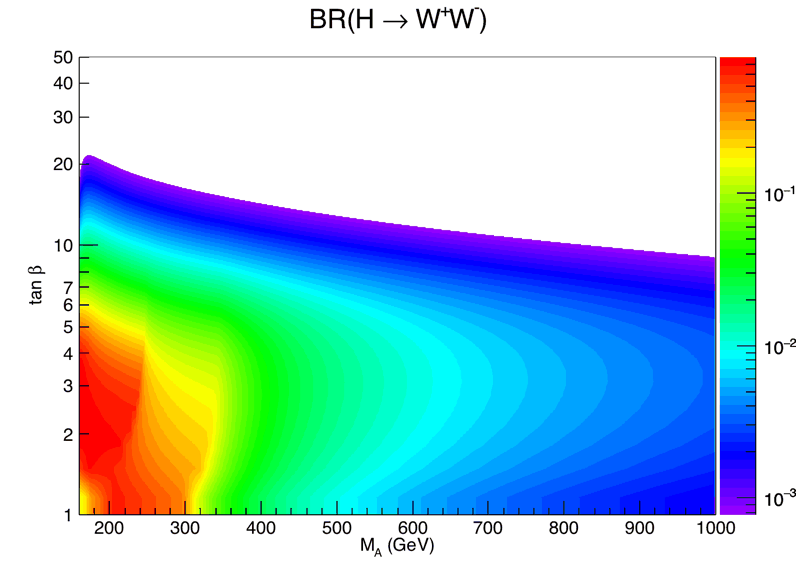}\hspace*{-2mm} 
\includegraphics[width=5.5cm,height=5.8cm]{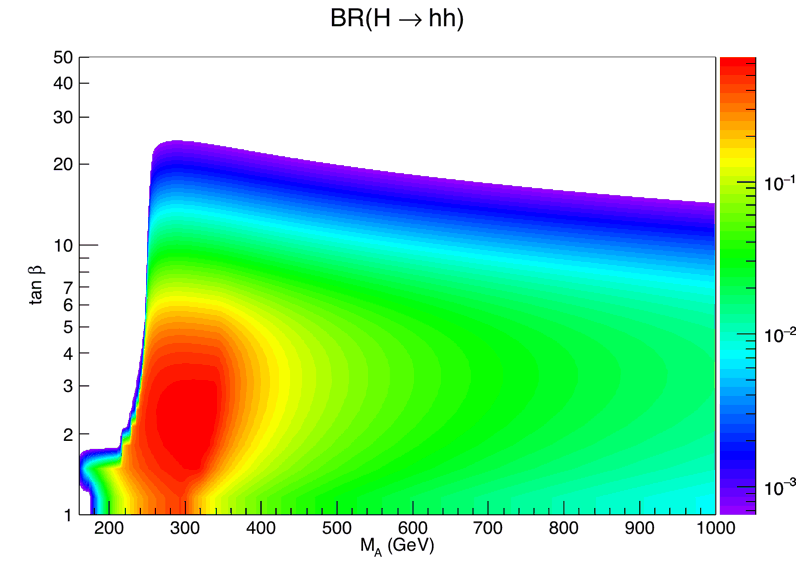}\hspace*{-2mm}  \includegraphics[width=5.5cm,height=5.8cm]{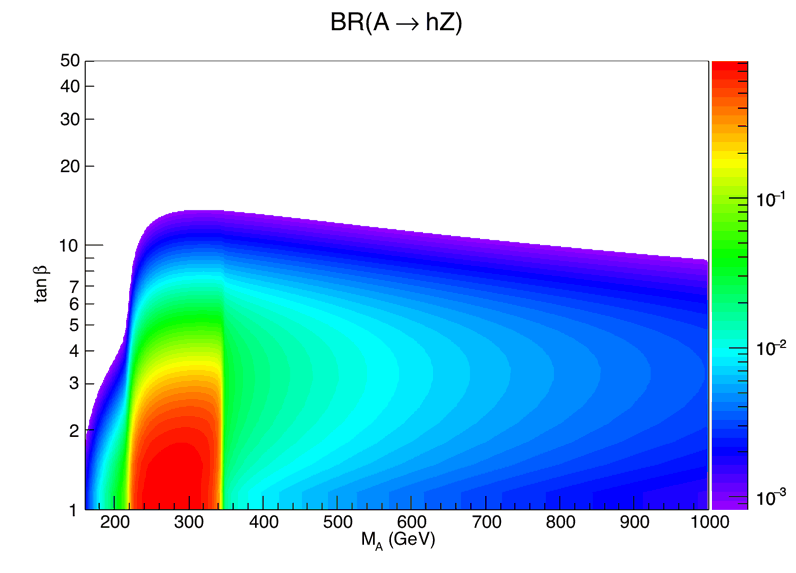}\hspace*{-2mm}  }
\vspace*{-.4cm}
\caption{The branching ratios of the neutral Higgs decays  $H\to WW,hh$
and $A\to hZ$ in the plane $[\tb, M_A]$ \cite{Djouadi:2015jea}. The rate for $H\to ZZ$ is about half that of $H\to WW$.}
\label{Fig:BR-lowtb}
\vspace*{-1mm}
\end{figure}

Other Higgs decay modes should nevertheless be considered and are shown in Fig.~\ref{Fig:BR-lowtb}. One first has $H\to WW,ZZ$ and $A\to hZ, H^\pm \to hW$. Their rates are  $\propto \cos^2(\beta-\alpha)$ and thus vanish in the decoupling limit. In fact, they are relevant only at low $\tan\beta$ and $M_A$ values.  
Channels like $H \to AZ, H^\pm W$,  $A\to HZ, H^\pm W$ or  $H^\pm \to AW, HW$
have phase--space suppressed rates or are kinematically forbidden since close to the 
decoupling limit, a near mass degeneracy $M_H \! \approx \! M_A \! \approx \!  M_{H^\pm}$ occurs.
The Higgs to Higgs mode $H\to hh$ has also a vanishing rate in the
decoupling limit and is important only at low $M_A$ and $\tan\beta$ values.

\begin{figure}[!h]
\vspace*{-1mm}
\centerline{
\includegraphics[scale=0.3]{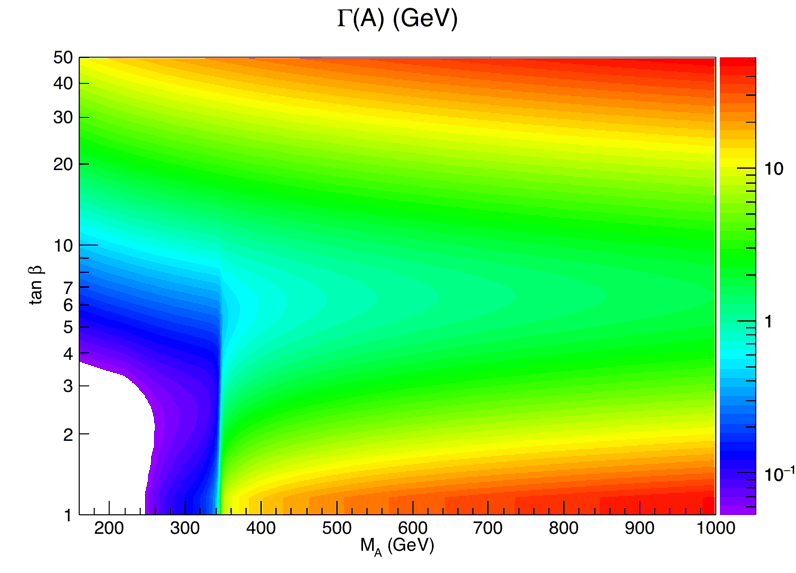}\includegraphics[scale=0.3]{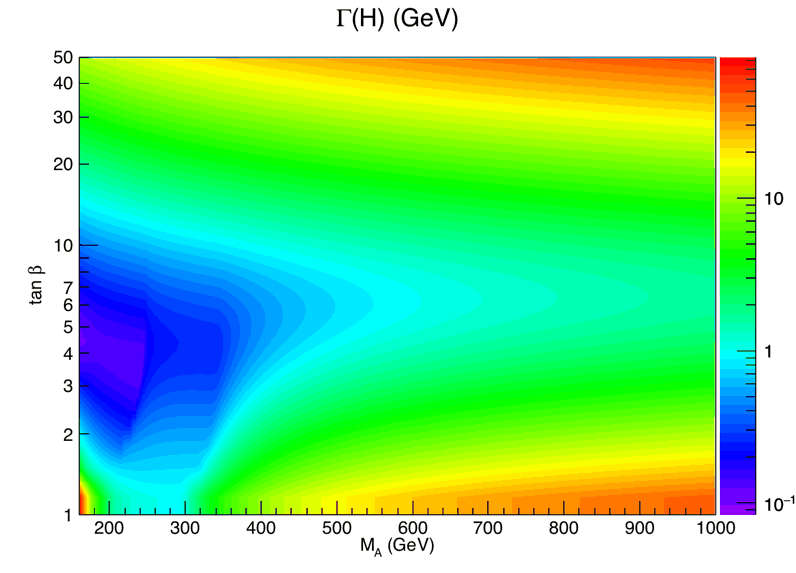} }
\vspace*{-1mm}
\caption{The $\Phi$ total decay widths $\Gamma_\Phi$ of the  heavier MSSM Higgs bosons $\Phi=A$ (left) and $\Phi=H$ (right) in the $[\tan\beta,M_{A}]$ plane.}
\label{fig:gamtot}
\vspace*{-1mm}
\end{figure}

The total Higgs decay widths are displayed for 
the $A$ and $H$ particles in Fig.~\ref{fig:gamtot}, again in the $[\tb, M_A]$ hMSSM plane. 
In the low and high $\tb$ regimes,  one can consider only the dominant fermionic decays of the $\Phi$ states and, to a good approximation, the total decay widths  read, up to phase space factors that we ignore and with the exception of the small $M_H$ and $\tan\beta$ areas in which bosonic decays of $H$ are present, 
\beq
\Gamma_H^{\rm tot} \approx \Gamma_A^{\rm tot} (\approx \Gamma_{H^\pm}^{\rm tot})  
\approx G_F M_{\Phi} / (4\sqrt{2} \pi) 
 \, [(m_\tau^2 + 3 \overline{m}_b^2)\tan^2 \beta + 3m_t^2 \cot^2\beta] \, . 
\label{gamtot}
\eeq
For $\tb \! \approx \! 1$ and $\tb  \! \approx  \! 60$, one obtains a total decay width that is approximately $\Gamma_\Phi^{\rm tot}  \! \approx  \! 5\% M_\Phi$ and, compared to the Higgs mass, it is not very large. Hence, to a good approximation the $A/H$ states  can be considered as narrow resonances in most cases.

 Note finally that compared to the SM,  the loop induced decays of the neutral Higgs states into $gg$ (the top quark loop is suppressed for $\tb>1$) as well as $\gamma\gamma$ and $Z\gamma$ (for which the $W$ loop is either absent or suppressed) are much smaller, especially that we are at high masses. Hence, only the fermionic decays above are relevant in general. 

 We move to the case of the charged Higgs boson whose couplings  to fermions follow that of the pseudoscalar $A$ state (and, in the decoupling limit, the heavier CP-even $H$ boson), $g_{H^\pm \bar tb} \propto  m_t \tb$ and $m_t {\rm cot}\beta$.  The coupling is large at low $\tb$ when the component $m_t/\tb$ is not suppressed and high $\tb$ values when the  component $m_b \tb$ is enhanced, so that many aspects 
discussed above hold also in this case \cite{Tome2}. At low mass, $M_{H^\pm} \lsim 170$ GeV, the $H^\pm$ boson will decay almost exclusively into $\tau\nu$ final states but some competition with the hadronic
decay channel $H^+ \to c\bar s$ will occur at very low $\tb$. At higher masses, $M_{H^\pm} \lsim 180$ GeV,
the $H^+ \to t\bar b$ decay becomes dominant. At low $\tan\beta$ it is overwhelming and even the ``exotic'' decay $H^+ \to Wh$ barely reaches a branching ratio of a few percent. At high $\tan\beta$, there will be the traditional ratio of about 10 between the branching fractions for the $tb$ and $\tau\nu $ decays.  All the others are negligible  at high mass, except the channel $H^+ \to c\bar b$ which can reach the percent level at low mass.

\begin{figure}[!h]
\vspace*{-3cm}
\begin{center} 
\centerline{
\includegraphics[scale=0.42]{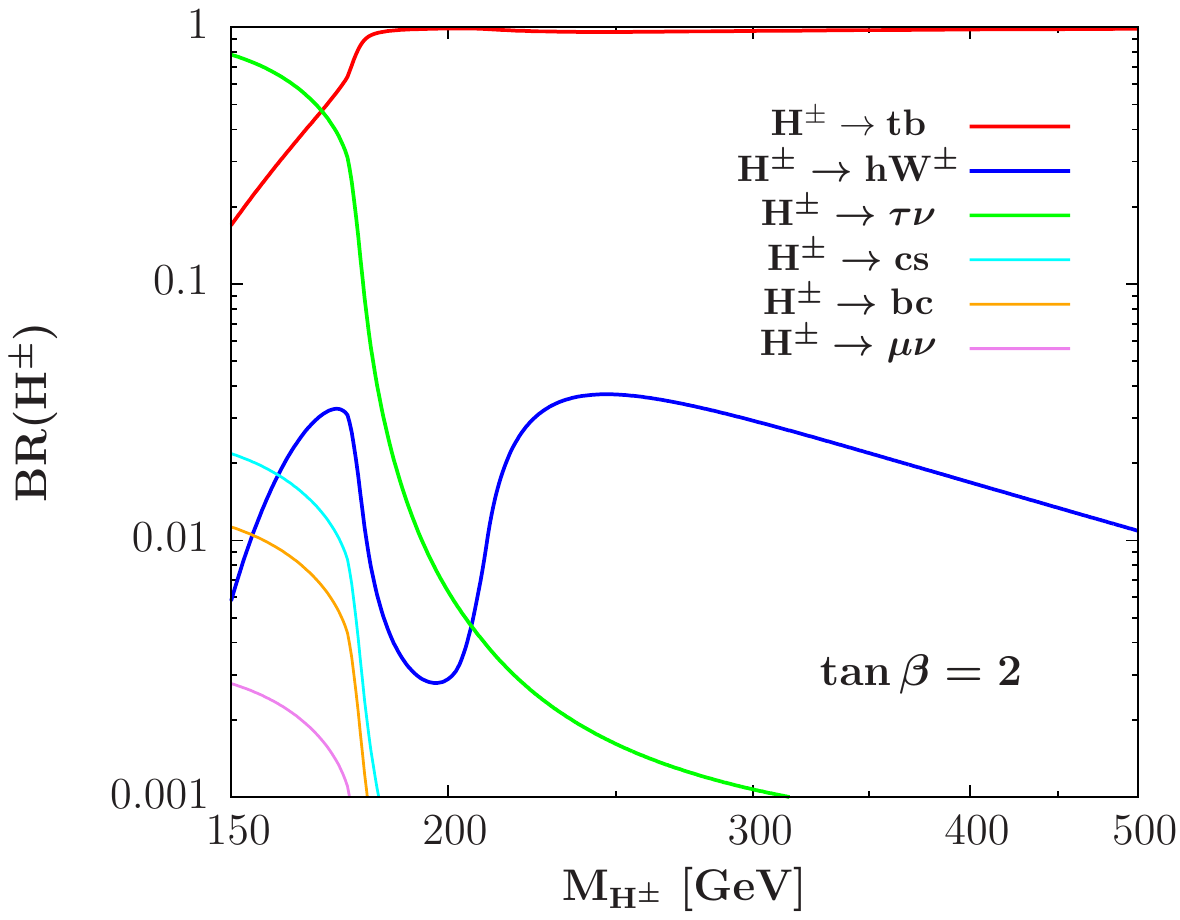}\hspace*{-0.7cm}
\includegraphics[scale=0.42]{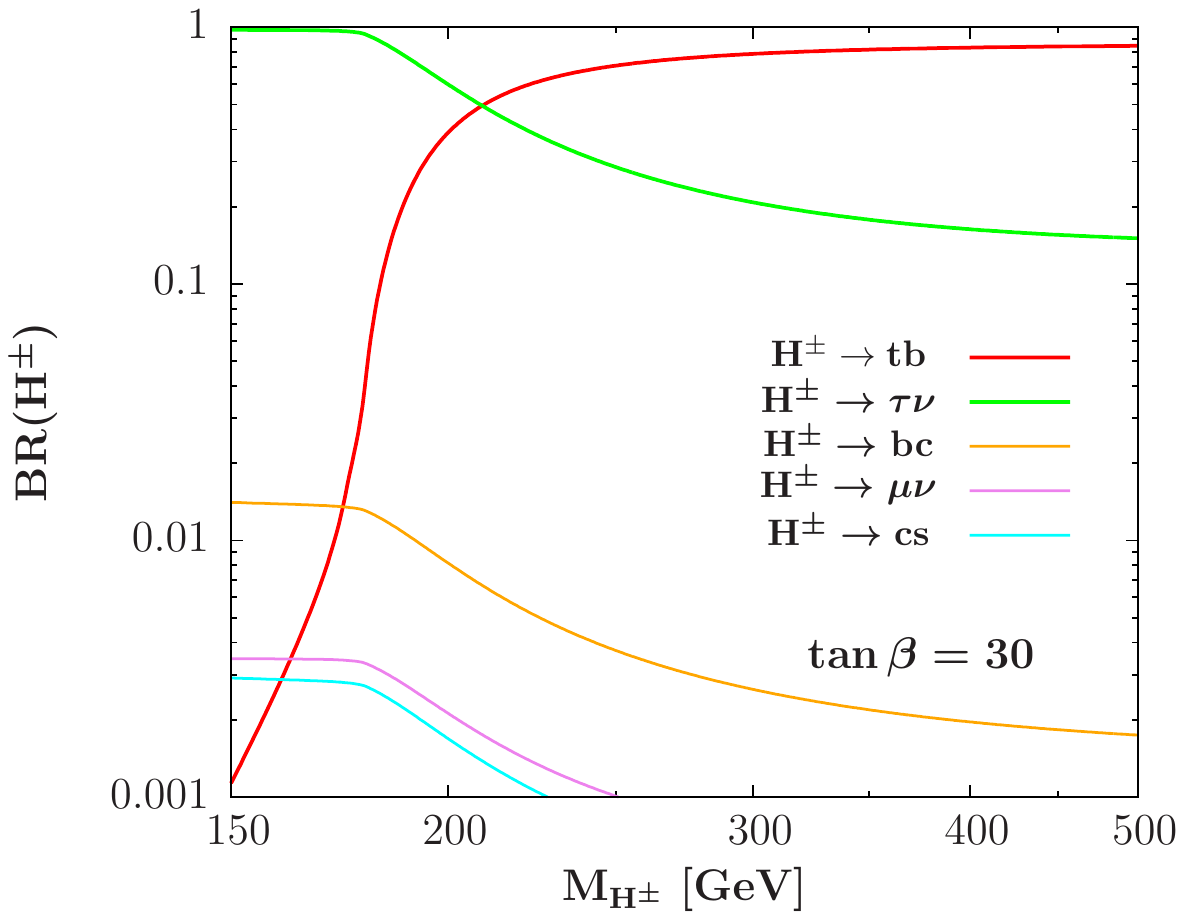} 
}
\end{center}
\vspace*{-3.9cm}
\caption{The branching ratios of the charged Higgs boson as a function of its mass
for $\tb=2$  (left) and $\tb=30$ (right) in the hMSSM.}
\label{fig:BRH+}
\vspace*{-2mm}
\end{figure}

The $H^\pm$ branching fractions are shown in Fig.~\ref{fig:BRH+} as a function of $M_{H^\pm}$ for two representative  $\tb$ values, $\tb=2$ and $\tb=30$

The previous discussion does not take into account the possibility of new decays of the heavy Higgs bosons, such as decays into supersymmetric particles~\cite{Djouadi:1996pj,Djouadi:1996mj}. When these channels are kinematically open and the couplings to the new particles are not small, they can significantly alter the previous pattern and some may even dominate. This could particularly be the case  for Higgs masses $M_{\Phi} <2m_t$ and small $\tan\beta$ values where only the $b\bar b$ and $\tau \tau$ decays are present and the Higgs coupling to these light fermions is not enhanced.  We will make some remarks about this possibility  in section 2.3.

\subsubsection{MSSM Higgs production at hadron colliders}
\label{sec:SUSY-prod}

The production mechanisms of the MSSM neutral Higgs bosons at hadron colliders are the same as those of the SM Higgs boson discussed in section 1.1.3: the cross sections are simply obtained by rescaling the SM amplitudes by the reduced couplings $g_{\Phi ff}$ and $g_{\Phi VV}$ of eqs.~(\ref{eq:gfhlo}) and (\ref{gHVVdecoup}), with the appropriate change of the form factors in the loop--induced processes for the CP--odd state $A$~\cite{Dawson:1996xz,Spira:1995rr,Dittmaier:2003ej,Harlander:2003ai,YR4}. As the latter has no tree--level couplings to gauge bosons, only the processes involving fermions are relevant in its case. The lighter $h$ boson is SM--like in the decoupling regime that is favored by the LHC data, and its production rates are close to those of the SM Higgs boson; we will thus focus on the heavier states. 

Near the decoupling limit, the $H$ and $A$ bosons are almost degenerate in mass and have similar couplings to fermions, so that their production cross sections are also very similar, except in a few cases that will be pointed out. For the numerical part, we summarize here the analysis of Ref.~\cite{Baglio:2015wcg}, performed in the hMSSM. The results for the main production processes are shown for the LHC with $\sqrt s=14$ TeV, for the three values $\tb=1,7$ and 30, which illustrate the low, intermediate and high $\tb$ regimes, and using the MSTW parton densities. The higher order corrections will be commented upon. 

\underline{Production in the gluon fusion mechanism}. 

The neutral Higgs bosons are produced in gluon fusion, $gg \to \Phi$, through loops involving mainly the top and bottom quarks. The rates depend on $M_\Phi$ and, strongly, on $\tb$. For small values, $\tb \approx 1$, the top quark loops dominate, as the couplings $g_{\Phi t t} \propto 1/\tb$ are large. For $M_\Phi \lsim 2m_t$, one can then use the effective theory in which the heavy top quark is integrated out and include the NLO~\cite{Djouadi:1991tka,Dawson:1990zj,Spira:1995rr} as well as the NNLO~\cite{ggHNNLO,ggHNNLO_2,ggHNNLO_3} and N$^3$LO \cite{ggHN3LO,ggHN3LO_2} QCD corrections, an approximation that is good for the top loop even  when $M_\Phi \gsim 2m_t$ provided the Born term contains the full quark mass dependence~\cite{Spira:1995rr}. While the LO amplitudes differ for the CP--even and CP--odd states, with the heavy--top form factors $A^H_{1/2}= \frac43$ and $A^A_{1/2}= 2$, the QCD corrections at NLO and NNLO are about the same~\cite{Spira:1993bb,Kauffman:1993nv,Harlander:2002vv,Ahmed:2016otz}. At high values, $\tb \gsim 10$, the top couplings are suppressed while the bottom couplings, $g_{\Phi b b} \propto \tb$, are enhanced, so that the $b$--quark loop, which contributes less than 10\% in the SM case, becomes dominant. The cross section then grows like $\tan^2\beta$, is enhanced by large logarithms $\log(m_b^2/M_\Phi^2)$, and can be much larger than for a SM--like Higgs boson of the same mass. As $M_\Phi \gg m_b$, one is in the chiral limit in which the CP--even and CP--odd rates are approximately the same; the bottom quark can no longer be integrated out, and the QCD corrections are known only at NLO with the exact quark mass dependence~\cite{Spira:1995rr}, with a $K$--factor $K^{b-{\rm loop}}_{\rm NLO}\approx 1.2$ much smaller than that of the top loop, $K^{t-{\rm loop}}_{\rm NNLO}\approx 2$~\cite{YR1}. For intermediate values, $\tb \approx 3$--10, the top coupling is already suppressed while the bottom coupling is not yet strongly enhanced, and the cross section is smaller than in the SM, with a minimum at $\tb \approx \sqrt{m_t / \bar m_b(M_\Phi)} \approx 7$. Here, the QCD corrections are safely included only at NLO. 

\begin{figure}[!h]
\vspace*{-.1mm}
\centerline{
\includegraphics[scale=0.74]{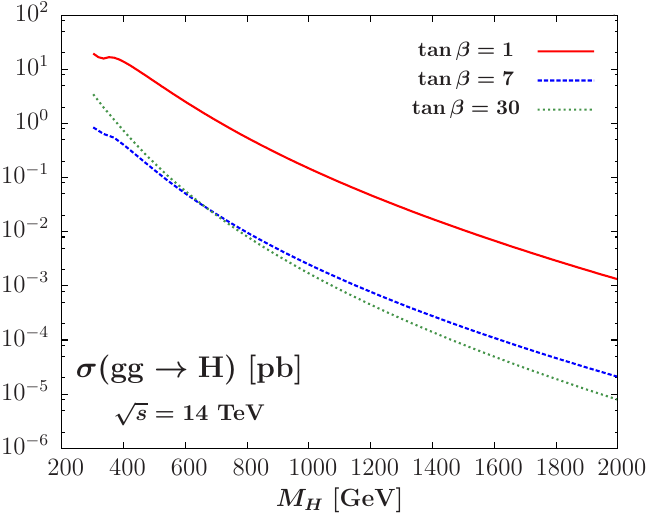}\hspace{-2mm}
\includegraphics[scale=0.74]{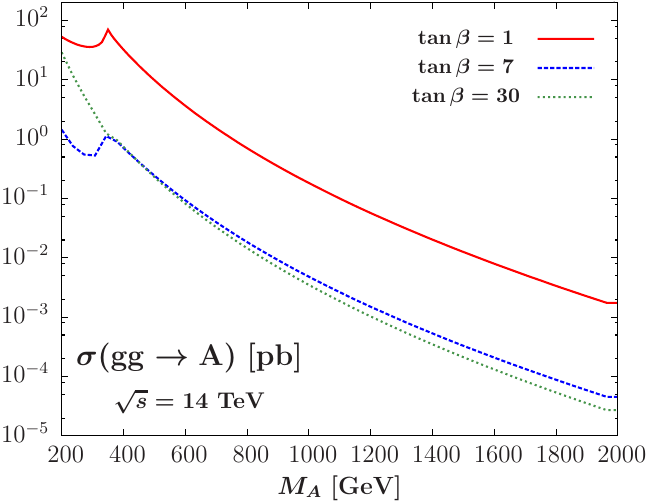}
}
\vspace*{-1mm}
\caption[]{The production cross sections of the CP--even $H$ or CP-odd $A$ in the gluon fusion mechanism in the hMSSM 
at the LHC with $\sqrt s=14$ TeV as a function of the Higgs mass. The MSTW PDFs and the values $\tb=1, 7, 30$ are used~\cite{Baglio:2015wcg}.} 
\label{fig:2HD-prod-gg}
\vspace*{-1mm}
\end{figure}

The cross sections are evaluated with the code {\tt SusHi}~\cite{Harlander:2012pb}, in which the hMSSM approach is implemented, with the full top and bottom quark loop contributions at NLO in QCD~\cite{Spira:1995rr,Harlander:2005rq}, the NNLO top contributions in the heavy--top limit~\cite{ggHNNLO,Harlander:2002vv} and the electroweak contributions of the light quarks~\cite{Aglietti:2004nj,Bonciani:2010ms}, with the scales $\mu_F=\mu_R= \frac{1}{2} M_\Phi$. They are shown in Fig.~\ref{fig:2HD-prod-gg} for the $H$ (left) and $A$ (right) states. The $H$ rates are smaller than for a SM--like state at low $\tb$, where the suppressed top loop still dominates, and much larger at high $\tb$, where the bottom loop is strongly enhanced; they are smallest for $\tb \approx 7$. For $\tb=30$, the $gg \to H$ cross section is one to two orders of magnitude larger than that of a SM--like Higgs boson of the same mass. The cross sections for $gg\to A$ are about the same as for $H$ production for $M_A\gsim 200\;$GeV, the agreement improving at higher $\tb$, where the decoupling regime is reached more quickly and the chiral limit applies. Noticeable differences occur only at low $\tb$, because of the different couplings and one--loop form factors, and near the $2m_t$ threshold, where the CP--odd amplitude develops a singularity (an artifact of the QCD corrections in the absence of a finite top width~\cite{Spira:1995rr}) while the CP--even one simply reaches a maximum. 

\underline{Production in association with heavy quark pairs}. 

The cross sections for $pp\to t\bar t \Phi$ and $b\bar b \Phi$ with $\Phi=H,A$ are those of the SM Higgs boson discussed in section 1.2.3 rescaled by the squares of the reduced Yukawa couplings, $\sigma (pp \to Q \bar Q \Phi )=g_{\Phi QQ}^2 \, \sigma_{\rm SM} (pp \to Q \bar Q \Phi)$, with $g_{\Phi QQ} \propto \tan^{-2I_Q^3}\beta$. At high $\tb$ values, the $\Phi bb$ couplings receive a direct correction $\Delta_b$ which will be discussed later.  As the gluon luminosities dominate at high energies, both processes are mainly generated by $gg$ fusion. For $t\bar t \Phi$, small mass effects ${\cal O}(m_t^2/M_\Phi^2)$ distinguish the CP--even and CP--odd cases at low Higgs masses. Since $g_{\Phi tt} \propto 1/\tb$, the process is significant only for $\tb \lsim 3$. 

\begin{figure}[!h]
\vspace*{-1mm}
\centering
\mbox{
\includegraphics[scale=0.74]{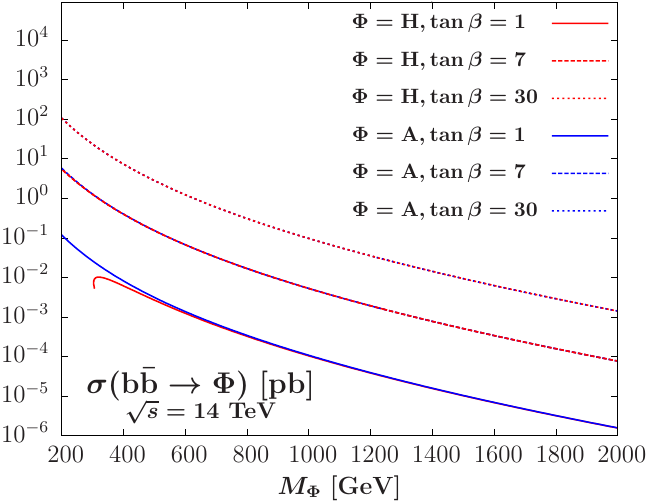}\hspace{2mm}
\includegraphics[scale=0.74]{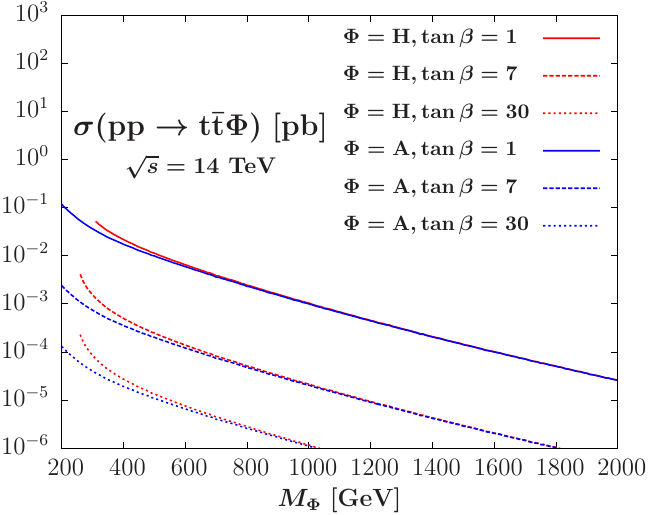}
}
\vspace*{-2mm}
\caption[]{The production cross sections of the CP--even $H$ or CP-odd $A$ in $b\bar b$ fusion and  
associated production with $t\bar t$  at the LHC with $\sqrt s=14$ TeV as a  function of the Higgs mass for the  values $\tb=1, 7, 30$ are used~\cite{Baglio:2015wcg}.} 
\label{fig:2HD-prod-main}
\vspace*{-3mm}
\end{figure}

The NLO QCD corrections lead to a $K$--factor of order unity, $K_{ttH} \approx 1.1$~\cite{BeenakkerttH_2,ReinaDawsonttH_2} and $K_{ttA} \approx 1.2$~\cite{Frederix:2011zi} for $M_\Phi\approx 125$ GeV at 14 TeV, and the LO cross sections, obtained with a modified version of the program {\tt HQQ}~\cite{Michael-web,Spira:1997dg} with scales $\mu_0= m_t +\frac12 M_\Phi$, are a reasonable approximation. They are shown in the right--hand side of Fig.~\ref{fig:2HD-prod-main}: they are sizable only for $\tb\!=\!1$ and not too high Higgs masses, reaching the fb level for $M_\Phi \approx 1$ TeV and $\tan\beta \approx 1$ at the LHC. The difference between the $A$ and $H$ rates at low $M_A$ and $\tb$ is due to the different masses and couplings, as we are outside the decoupling regime in this case.

In contrast, the $pp \to b\bar b \Phi$ rates are strongly enhanced at high $\tb$, as $g_{\Phi bb} \propto \tan\beta$, and are almost identical for $H$ and $A$, as the chiral limit holds and $g_{Hbb}\simeq g_{Abb}$ in the decoupling regime. The large logarithms $\log(Q^2/m_b^2)$ generated by gluon splitting are resummed by considering the fusion process $b\bar{b}\to\Phi$ in the five--flavor scheme~\cite{Dicus:1988cx}, the requirement of one or two high--$p_T$ $b$--quarks being accounted for by the NLO~\cite{Dicus:1998hs,Balazs:1998sb,Campbell:2002zm,Maltoni:2003pn} or NNLO~\cite{Harlander:2003ai} corrections, which are the same for the CP--even and CP--odd states. The cross sections, obtained with {\tt SusHi} at NNLO with $\mu_R = \mu_F = \frac12 M_\Phi$ and the running mass $\bar m_b(M_\Phi)$ in the Yukawa coupling, are shown in the left--hand side of Fig.~\ref{fig:2HD-prod-main}. They are extremely large for $\tb=30$: at the LHC, they are comparable to the $gg \to \Phi$ rates at low $M_\Phi$ and decrease less steeply with the Higgs mass. At high $\tb$, $b\bar b \Phi$ production is thus the dominant process for the heavy neutral Higgs bosons of the MSSM. 

\begin{figure}[!h]
\centering
\includegraphics[width=0.48\textwidth]{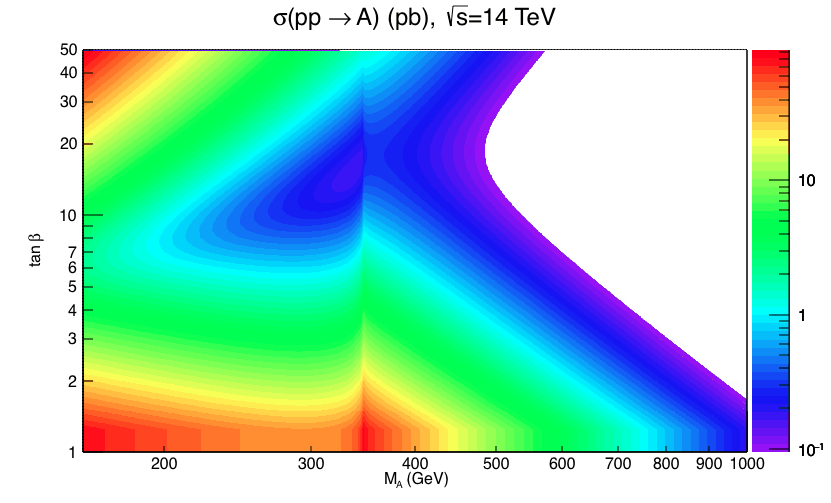}\hfill
\includegraphics[width=0.48\textwidth]{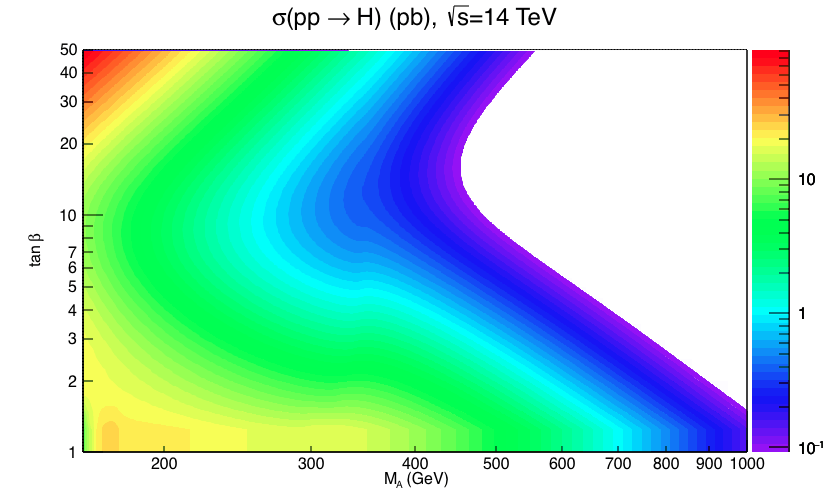}\\[1mm]
\includegraphics[width=0.48\textwidth]{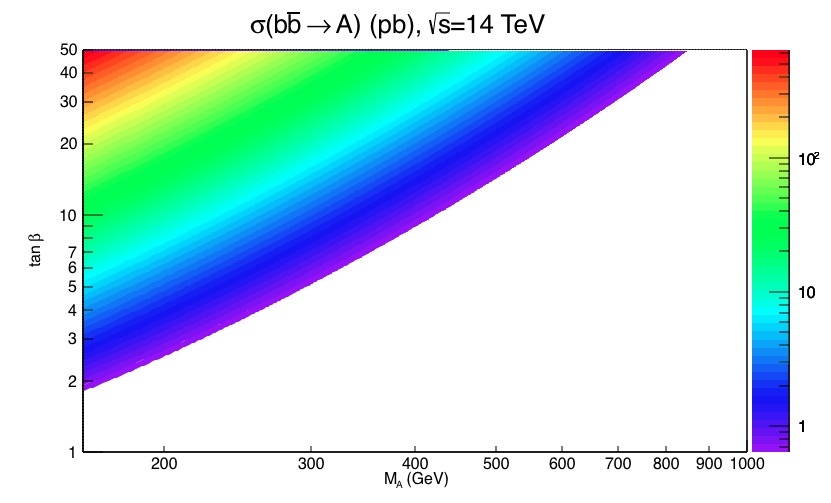}\hfill
\includegraphics[width=0.48\textwidth]{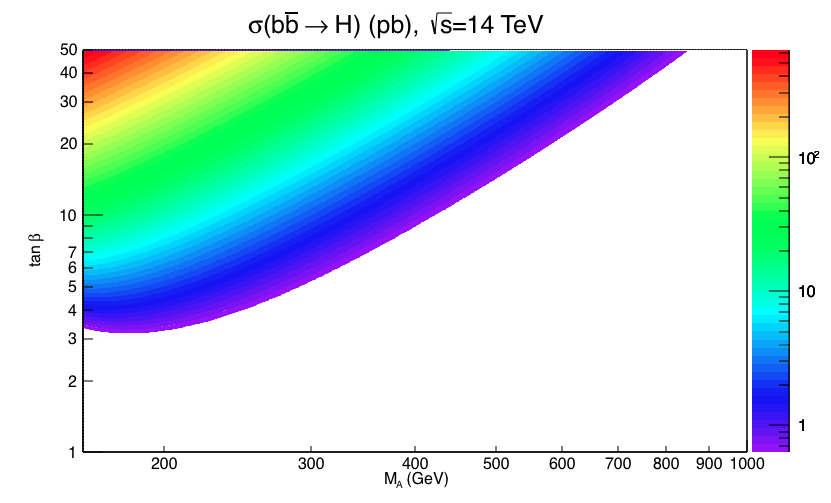}
\vspace*{-2mm}
\caption{The production cross sections of the $A$ (left) and $H$ (right) bosons in the gluon fusion (top) and $b\bar b$ fusion (bottom) processes at the LHC with $\sqrt s=14$ TeV in the $[M_A,\tb]$ plane of the hMSSM; from Ref.~\cite{Djouadi:2015jea}.}
\label{fig:hMSSM-xs-plane}
\vspace*{-1mm}
\end{figure}

The cross sections in the two main channels, gluon fusion and $b\bar b$ fusion, are summarized for the hMSSM in the $[M_A,\tb]$ plane in Fig.~\ref{fig:hMSSM-xs-plane} for the LHC at $\sqrt s=14$ TeV~\cite{Djouadi:2015jea}. The $gg\to H/A$ rates are largest at low $\tb$, where the top quark loop dominates, and decrease steeply with the mass above the $t\bar t$ threshold; the $b\bar b\to H/A$ rates exceed the gluon--fusion ones for $\tb\gsim 10$ and grow like $\tan^2\beta$.

\underline{Processes suppressed in the decoupling regime}. 

\begin{figure}[!h]
\vspace*{-1mm}
\centering
\mbox{
\includegraphics[scale=0.74]{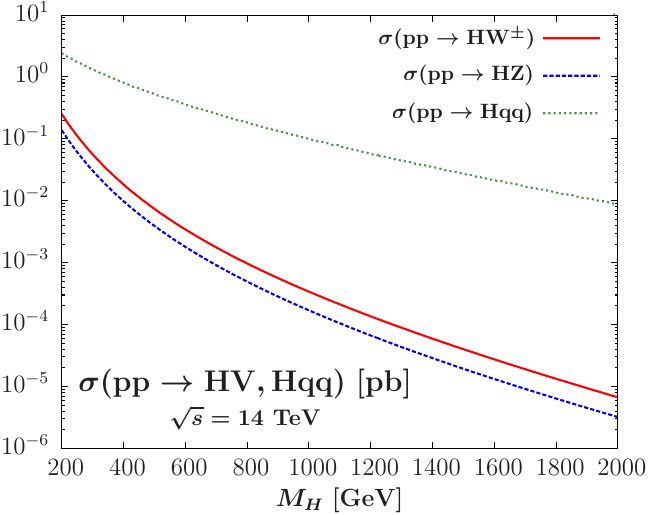}
\includegraphics[scale=0.74]{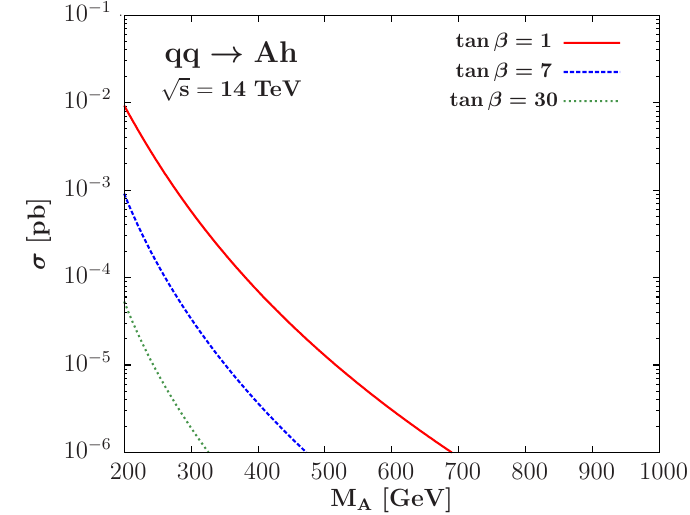}
}
\vspace*{-5mm}
\caption[]{The production cross sections at the LHC with $\sqrt s=14$ TeV as a function of the Higgs mass
for the processes that are suppressed by Higgs mixing: $pp \to HV, Hqq$ (left) and $q\bar q \to Ah$ (right). The $HVV$ couplings in the left panel are set to 1.} 
\label{fig:2HD-prod-mix}
\vspace*{-3mm}
\end{figure}

Higgs--strahlung and vector boson fusion, which require the $HVV$ couplings, do not occur for the pseudoscalar $A$ and are strongly suppressed for the $H$ state, since $g_{HVV}= \cos(\beta-\alpha)$ vanishes at high Higgs masses. Their observation would thus signal a departure from the decoupling regime, and would allow a direct measurement of $g_{HVV}$, as both cross sections scale like $g_{HVV}^2$, complementary to the indirect one from the SM--like $h$ rates, $g_{hVV}^2 =1- g_{HVV}^2$. The cross sections are shown in the left--hand side of Fig.~\ref{fig:2HD-prod-mix} for $g_{HVV}=1$; as for the SM Higgs boson, they are much larger in VBF than in Higgs--strahlung and drop less steeply with $M_H$. Similarly, the process $q\bar q \to Z^*\to hA$, shown in the right--hand side of the figure for $g_{ZhA}=1$, is suppressed by $g_{ZhA}^2=\cos^2(\beta-\alpha)$ and would also probe the departure from decoupling.

\underline{Neutral Higgs pair production}. 

Pairs of neutral Higgs bosons can be produced in $q\bar q$ annihilation, $q\bar q \to Z^* \to hA, HA$, as we have seen before but also in gluon fusion through heavy quark box and triangle diagrams, $gg \to hh, HH, hH, AA, hA$ and $HA$, the triangle diagrams being sensitive to the trilinear Higgs couplings~\cite{Djouadi:1999rca,Hespel:2014sla}. The $q\bar q \to \phi A$ cross sections are, up to coupling and phase--space factors, those of Higgs--strahlung, with the Drell--Yan QCD corrections evaluated at the scale $M_{A\phi}$; they are proportional to $g_{hAZ}^2=\cos^2(\beta -\alpha)\to 0$ and $g_{HAZ}^2= \sin^2(\beta -\alpha)\to 1$ in the decoupling limit. Hence, $hA$ production leads so small rates except far from decoupling, at $\tb \approx 1$ and low $M_A$ values, while $HA$ production is suppressed only by phase space and is almost independent of $\tb$; it might be observable for $M_A \lsim 0.5$ TeV. 

\begin{figure}[!h]
\vspace*{-2mm}
\centering
\mbox{\hspace*{-2mm}
\includegraphics[scale=0.48]{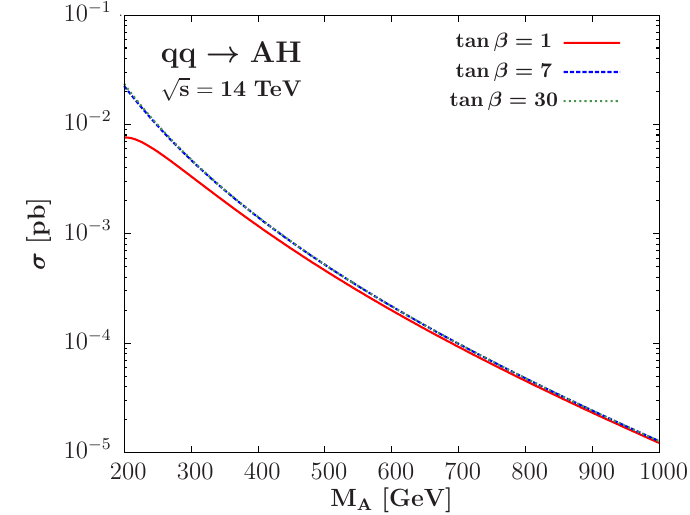}\hspace*{-2mm}
\includegraphics[scale=0.48]{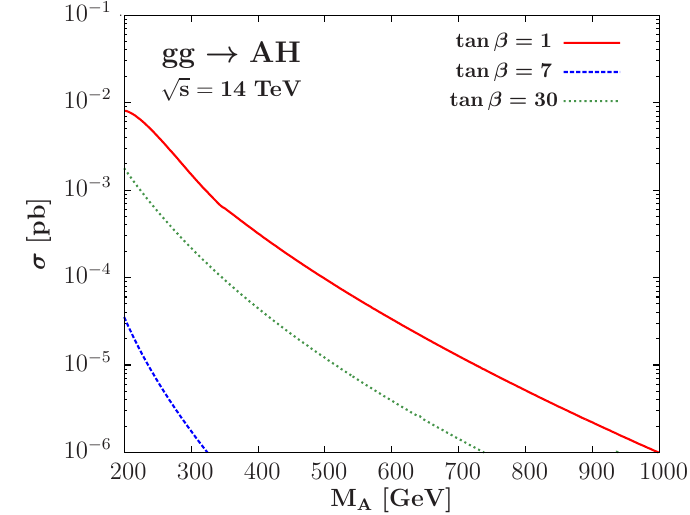}\hspace*{-2mm}
\includegraphics[scale=0.48]{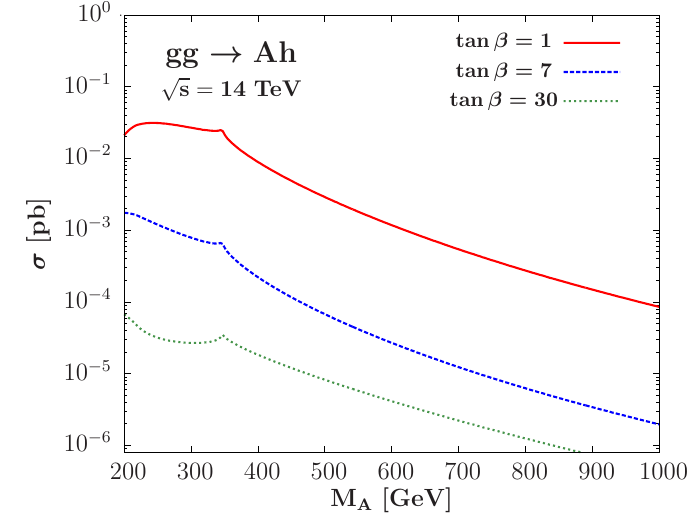}
}
\vspace*{-5mm}
\caption[]{The cross sections for the pair production of a CP-even and CP-odd Higgs boson: 
the tree--level $q\bar q \to AH$ and the loop induced $gg \to AH, Ah$ modes at $\sqrt s=14$ TeV as a function of $M_A$  and for the values $\tb=1, 7, 30$.} 
\label{fig:2HDM-prod-pair}
\vspace*{-2mm}
\end{figure}

 In gluon fusion, the triangle diagrams involve the exchange of the $h$ and $H$ states (for $AA$, $hH$, $HH$ and $hh$ production) or of the $A$ state (for $hA$ and $HA$ production). In the MSSM, the only possible resonant channel is $gg \to H\to hh$, but both the $Hhh$ coupling and the ${\rm BR}(H\to hh)$ are very small in the decoupling regime, $M_A \gsim 350$ GeV for $\tb \approx 1$.  Other possible resonant channels such as $gg\to H\to AA$ or $H^+H^-$ as well as channels in which a resonant Higgs boson decays into a lighter one and a $Z$ boson  are disfavored by phase space as all heavy Higgs masses are close to each other. The $gg\to hA$ and $HA$ rates, evaluated at LO with the program {\tt HPAIR}~\cite{Michael-web} (the NLO corrections are not known for the dominant $b$--loop contributions at high $\tb$), are shown in Fig.~\ref{fig:2HDM-prod-pair}, together with the $q\bar q \to HA$ process (left). The $gg \to HA$ rates are largest at low or high $\tb$, when one of the $\Phi tt$ or $\Phi bb$ couplings is large, but are limited by phase space, while $gg\to hA$ is significant only for $\tb \approx 1$, through the top quark box diagrams. Pairs of Higgs bosons can also be produced in $b\bar b$ fusion, but the rates stay modest even at very high $\tb$ and energies.

\underline{Charged Higgs production}. 

\begin{figure}[!ht]
\vspace*{1mm}
\centering

\mbox{
\hspace*{-4mm}
\includegraphics[scale=0.48]{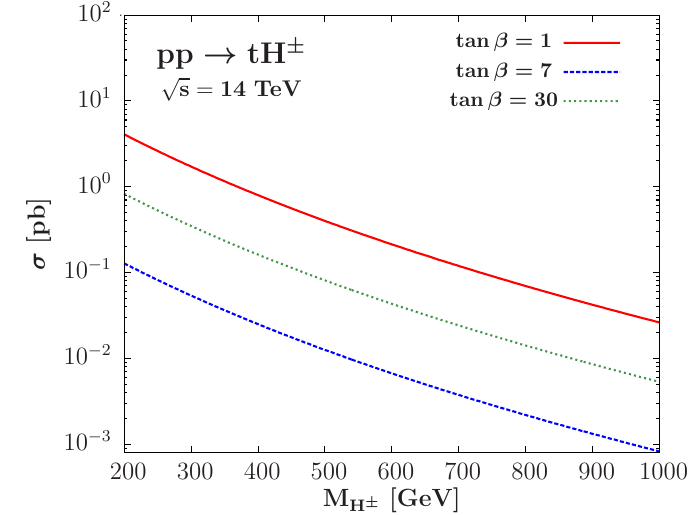}\hspace*{-2mm}
\includegraphics[scale=0.48]{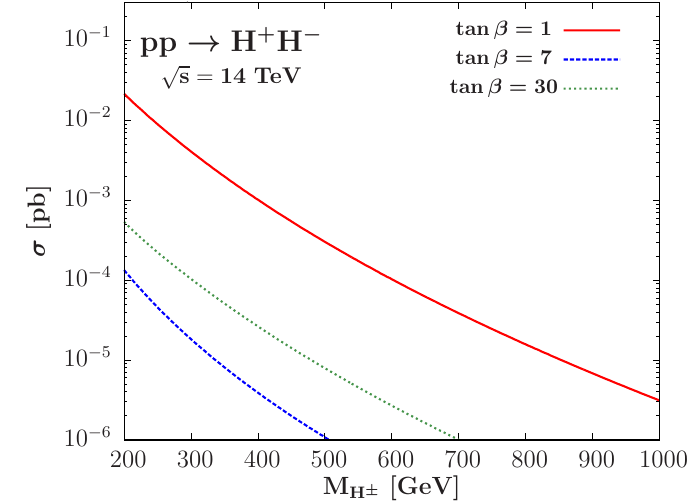}\hspace*{-2mm}
\includegraphics[scale=0.48]{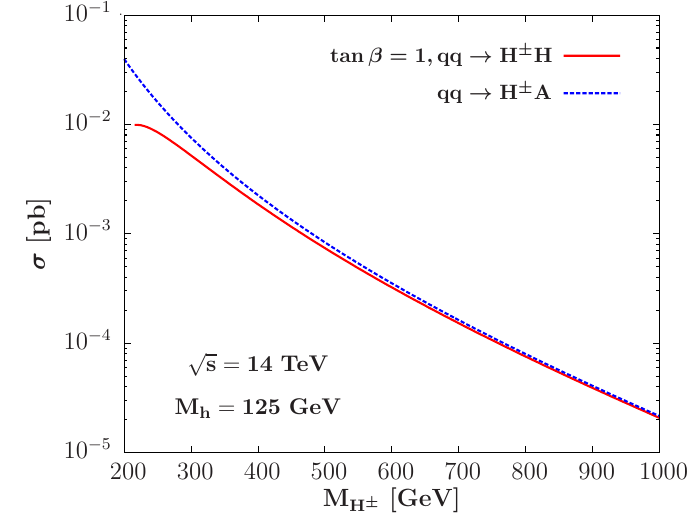}  
}
\vspace*{-3mm}
\caption[]{The $H^\pm$ production rates as  functions of $M_{H^{\pm}}$
at $\sqrt{s}\!=\!14$ TeV for $\tb\!=\!1,7$ and 30. The considered processes are  associated 
production with a top quark $gb \to H^- t$ (left), pair production in  $q\bar q$ annihilation 
and loop induced $gg$ fusion  $pp\to q\bar q \!+\! gg \to H^+H^-$  (center) 
and associated Higgs production,  $q\bar q \! \to H^\pm \!+\!h,H,A$ for $\tb=1$ only (right).}
\label{fig:prodH+}
\vspace*{-6mm}
\end{figure}

 The charged Higgs bosons, in the mass range $M_{H^\pm} \lsim m_t-m_b$, are dominantly produced in top quark decays, $t \to H^+ b$, whose branching ratio is large at low or high $\tb$, where the coupling $g_{H^\pm tb} \propto m_t\cot\beta+ m_b \tb$ is large, and is above the percent level even for $\tb \approx 7$. Given the huge $t\bar t$ cross sections, all $\tb$ values can be probed through the dominant decay $H^\pm\to \tau \nu$: the searches by ATLAS and CMS had already excluded $M_{H^\pm} \lsim 140$ GeV for any $\tb$ value at the time of Ref.~\cite{Baglio:2015wcg}, and masses up to the kinematical limit, $M_{H^\pm} \approx 170$ GeV, can be probed with more data; the present constraints are discussed in \S\ref{sec:SUSY-LHC}. 
  Heavier charged Higgs bosons are mainly produced in association with top and bottom quarks, $gg, q\bar q \to tH^- \bar{b} + \bar{t}H^+ b$, with rates that are large at low or high $\tb$ and minimal for $\tb \approx \sqrt{m_t/ \bar m_b}$. The NLO QCD corrections are significant~\cite{Flechl:2014wfa,Dittmaier:2009np,Berger:2003sm}; as for $b\bar b\Phi$, the large logarithms $\log (m_b/\mu_F)$ are resummed by considering the process $gb \to H^- t$ in the five--flavor scheme, with optimal scales $\mu_F= \frac12 \mu_R = \frac12 (M_{H^{\pm}}+m_{t})$. The cross sections, evaluated at NLO with the program {\tt Prospino}~\cite{Beenakker:1996ed,Plehn:2002vy} and the CTEQ parton densities~\cite{Nadolsky:2008zw}, are shown in the left--hand side of Fig.~\ref{fig:prodH+}: for low and high $\tb$, they exceed 10 pb only for $M_{H^\pm} \lsim 200$ GeV and at an energy of 14 TeV. In the general MSSM, the $\Delta_b$ corrections~\cite{Deltab1+Deltab2_4,Noth:2008tw} also affect this process as we will see.

Charged Higgs bosons can also be produced in pairs, first in $q\bar q$ annihilation through $\gamma$ and $Z$ exchange, with a cross section that depends only on $M_{H^\pm}$. The NLO Drell--Yan QCD corrections lead to about a 30\% increase~\cite{Altarelli:1979ub}. There is also the loop--induced $gg\to H^+ H^-$ process, which includes the $s$--channel the contributions  $gg\to h,H \to H^+H^-$; the scales are taken to be $\mu_F\!=\! \mu_R \!=\!2 M_{H^{\pm}}$ and $\mu_F\!=\! \frac12 \mu_R\! =\!\frac12 M_{H^{\pm}}$, respectively.  The combined rates, shown in the central panel of Fig.~\ref{fig:prodH+}, are dominated by $gg$ fusion; they are small at 14 TeV. Finally, associated production with a neutral Higgs boson, $q\bar q' \! \to \! W^* \! \to \! \Phi H^\pm$ with $\Phi=h,H,A$, follows Higgs--strahlung with the proper coupling and phase--space factors: summing the two charges, the $HH^\pm$ rates are about twice as large as the $HA$ ones for $M_{H^\pm} \sim M_A$, the $AH^\pm$ rates follow those of $HH^\pm$ in the decoupling limit, and the $hH^\pm$ rates are negligible except at low $\tb$. They are shown in Fig.~\ref{fig:prodH+} (right) for $\tb = 1$.

\subsubsection{Impact of the superparticle spectrum}
\label{sec:SUSY-spectrum}

An important question would be if the MSSM Higgs production times decay rates are or are not 
affected by the presence of supersymmetric particles~\cite{Djouadi:1998az,Tome2}. These could have  
several impacts. First, they could contribute virtually to the processes and modify the 
production cross sections and decay branching ratios. This issue is directly related to the 
third assumption of the hMSSM, namely that the couplings of the Higgs bosons are 
simply given by eqs.~(\ref{eq:gfhlo})--(\ref{eq:Hhh}) and no direct correction is involved. 
Second, SUSY particles could appear in the decays of the Higgs particles and alter  the branching ratios for the standard channels that are searched for. This possibility 
would also invalidate the simple hMSSM approach as some SUSY parameters would 
be then required to describe Higgs phenomenology. Finally, the decay of supersymmetric particles that are light enough to be produced at the LHC,  could be a new source of MSSM Higgs bosons. These issues have been discussed in \S II.2 and \S II.3 and will also be discussed in chapter~\ref{chap:4}.  Here, we simply summarize the main points and some updates which have been made since then. 

\underline{Loop contributions of supersymmetric particles}.

In the MSSM, the loop--induced processes are those in which SUSY particles can have the largest impact. At LO, the partonic cross sections for the production of the neutral Higgs bosons in gluon fusion can be written in terms of their gluonic decay widths as~\cite{Tome2,Spira:1997dg}
\bea
\hat\sigma_{\rm LO}(gg\to\Phi)=\sigma_0^\Phi\,M_\Phi^2\,\delta(\hat s-M_\Phi^2)\, ,\qquad \sigma_0^\Phi={\pi^2}/({8M_\Phi^3})\times \Gamma_{\rm LO}(\Phi\to gg)\, ,
\eea
with, for the CP--even $\Phi=h,H$ and CP--odd $\Phi=A$ states,
\bea
\sigma_0^{h,H}&=&\frac{G_\mu\alpha_s^2}{288\sqrt2\,\pi}\left|\frac34\sum_Q g_{\Phi QQ}\,A^\Phi_{1/2}(\tau_Q)+\frac34\sum_{\tilde Q} g_{\Phi\tilde Q\tilde Q}\,\frac{M_Z^2}{m_{\tilde Q}^2}\,A^\Phi_0(\tau_{\tilde Q})\right|^2 , \nonumber \\
\sigma_0^{A}&=&\frac{G_\mu\alpha_s^2}{288\sqrt2\,\pi}\left|\frac34\sum_Q g_{AQQ}\,A^A_{1/2}(\tau_Q)\right|^2 ,
\label{eq:ggPhi-SUSY}
\eea
where the sums run over the heavy quarks $Q=t,b$, with the reduced couplings of eq.~(\ref{eq:gfhlo}), and over the squarks $\tilde Q=\tilde t_{1,2},\tilde b_{1,2}$, with the couplings $g_{\Phi\tilde Q\tilde Q}$ normalized as in \S II.1; there is no squark contribution to $gg\to A$ at this order, as the $A\tilde Q_i\tilde Q_i$ couplings are forbidden by CP invariance. Similarly, the partial widths of the two--photon decays read~\cite{Tome2,Spira:1997dg}
\bea
\Gamma(h,H\to\gamma\gamma)&\!=\!&\frac{G_\mu\alpha^2M_\Phi^3}{128\sqrt2 \pi^3}\bigg|\sum_f N_cQ_f^2 g_{\Phi ff} A^\Phi_{1/2}(\tau_f)\!+\!g_{\Phi VV}A^\Phi_1(\tau_W)\!+\!\frac{M_W^2\lambda_{\Phi H^+H^-}}{2c_W^2M_{H^\pm}^2}A^\Phi_0(\tau_{H^\pm}) \nonumber \\
&&+\sum_{\chi_i^\pm}\frac{2M_W}{m_{\chi_i^\pm}}\,g_{\Phi\chi_i^+\chi_i^-}\,A^\Phi_{1/2}(\tau_{\chi_i^\pm})+\sum_{\tilde f}N_cQ_{\tilde f}^2\,g_{\Phi\tilde f\tilde f}\,\frac{M_Z^2}{m_{\tilde f}^2}\,A^\Phi_0(\tau_{\tilde f})\bigg|^2 , \nonumber \\
\Gamma(A\to\gamma\gamma)&\!=\!&\frac{G_\mu\alpha^2M_A^3}{128\sqrt2\,\pi^3}\bigg|\sum_f N_cQ_f^2\,g_{Aff}\,A^A_{1/2}(\tau_f)+\sum_{\chi_i^\pm}\frac{2M_W}{m_{\chi_i^\pm}}\,g_{A\chi_i^+\chi_i^-}\,A^A_{1/2}(\tau_{\chi_i^\pm})\bigg|^2 ,
\label{eq:Phigamgam-SUSY}
\eea
which include, besides the fermion and $W$ loops of the SM, the contributions of the charged Higgs bosons, the charginos and the sfermions, with the couplings of \S II.1. With $\tau_i=M_\Phi^2/4M_i^2$ and the function $f(\tau)$ introduced in eq.~(\ref{eq:formfactors}), the form factors are
\bea
&&A^H_{1/2}(\tau)=2[\tau+(\tau-1)f(\tau)]\,\tau^{-2},\quad A^H_1(\tau)=-[2\tau^2+3\tau+3(2\tau-1)f(\tau)]\,\tau^{-2}, \nonumber \\
&&A^H_0(\tau)=-[\tau-f(\tau)]\,\tau^{-2},\quad A^A_{1/2}(\tau)=2\tau^{-1}f(\tau)\, ,
\eea
which approach, for heavy loop particles, the values $A^H_{1/2}\to\frac43$, $A^H_1\to-7$, $A^H_0\to\frac13$ for the CP-even and $A^A_{1/2}\to2$ for the CP-odd case. In this limit, the $gg\to A$ cross section is $(3/2)^2$ times larger than that for a CP--even state with the same couplings as we saw earlier. 

Nevertheless, since the superparticles do not couple to the Higgs bosons proportionally to their masses,  the new  contributions in the $\gamma\gamma$ decays are suppressed by the masses of the particles in the loop, $\propto M_Z^2/m_{\tilde f}^2$ for the sfermions and $\propto M_W/m_{\chi^\pm}$ for the charginos, while in the Higgs-$gg$ vertex, squark contributions will be damped by powers of the squark mass squared $\propto 1/ \tilde m^2_Q$.  This could be the case, for instance, of the stop contributions in the $gg\to h$ and $h\to\gamma\gamma$ processes \cite{Dawson:1996xz,Djouadi:1998az,papers-mass,papers-mass_2,papers-mass_3,Djouadi:1997rp} and for the heavy $H$ state, at intermediate $\tan\beta$ values, when the top loops are suppressed while those of the bottom are not sufficiently enhanced.

Nevertheless,  as discussed previously,
one needs a large SUSY scale $M_S \gg 1$ TeV to accommodate an $h$ boson with a mass of $M_h \approx 125$ GeV and dedicated searches at the LHC exclude supersymmetric particles, in particular squarks, including those of the third generation, with masses below a TeV or more. Hence, in most cases, the SUSY loop contributions to the production processes should be small and can be ignored, as is done in the hMSSM.

\underline{SUSY contributions to the Higgs couplings}  
               
SUSY particles can also have a large impact through the Higgs couplings to fermions, via the direct vertex corrections discussed in \S\ref{sec:SUSY-RC}, which are not described by the hMSSM. As already discussed, they are important only for the $b$--quark couplings at high $\tb$ and large $\mu$, as they grow like $\mu \tan\beta$. In the case  of heavy sparticles, the $\Delta_b$ correction of eq.~(\ref{Delb}) can be approximated by the simple expression~\cite{Deltab1+Deltab2_4}
\bea
\Delta_b \simeq  \bigg[
\frac{2\alpha_s}{3\pi} m_{\tilde{g}} /{\rm max}(m_{\tilde{g}}^2, m_{\tilde{b}_i}^2) +
\frac{\lambda_t^2}{16\pi^2} A_t /{\rm max}(\mu^2, m_{\tilde{t}_i}^2) \bigg]
\mu \tb.
\eea
They affect mainly the heavier Higgs couplings that become in the limit 
$M_A\! \gg\! M_Z$, $g_{Hbb} \approx g_{Abb}  \approx g_{H^\pm tb} \approx  {\tb}/({1+\Delta_b}) ~~{\rm for~}\tb \gg 1$. 
For the lighter $h$ state, the coupling $g_{hbb}$ is not affected in this limit and  
stays SM--like. Nevertheless, as already discussed in section 2.1.3, this correction has only a  limited impact in the case of the full $pp\to \Phi \to \tau  \tau$ process with $\Phi=H/A$ as the correction appears in both the production cross  section 
\bea
\sigma( gg+ b\bar b \to \Phi) \propto (1+ \Delta_b)^{-2} \, ,  
\eea
and in the $\Phi \to \tau\tau$ decay branching fractions, 
\bea
{\rm BR}(\Phi \to \tau\tau)= \Gamma(\Phi \to \tau\tau)/[(1+ \Delta_b)^{-2}\Gamma(\Phi 
\to b\bar b)+ \Gamma(\Phi \to \tau\tau)]\, ,
\eea
and it largely cancels out in the cross section times branching fraction 
\bea
\sigma \times {\rm BR}/ (\sigma \times {\rm BR})_{\Delta_b=0} \simeq  1-   \Delta_b/5  \, .
\eea

Hence, only when the $\Delta_b$ correction is huge and close to  unity that its impact on the $pp \! \to \! \Phi \to \tau\tau$  production rate is of the order of the theoretical uncertainty of ${\cal O}$(10-20\%).
  At low and intermediate $\tb$ values, the $\Delta_b$ correction should have a negligible impact. 
Nevertheless, this is not the case of all process and, in particular, the search channel
$pp\! \to \! \Phi$ with $\Phi \! \to \! b\bar b$ in which the $\Delta_b$ impact is in fact 
doubled in the production times decay rates. Another process in which this correction might play a role is the $pp \! \to \! H^\pm bt$ production mode;  the  branching ratio for $H^+\to  tb$ for $M_{H^\pm} \gsim 200 $ GeV is close to unity both at low and high $\tb$ and it not affected by $\Delta_b$. But again, for multi TeV stop and sbottom masses and weak scale $\mu$ parameter, the corrections should have a limited impact on the Higgs searches.

\underline{Higgs decays into supersymmetric particles}

For the last option, namely that light SUSY particles could contribute to the decays  of the Higgs bosons, the situation is also relatively simple and was discussed in \S II.2.4 to which we refer for details. Here we simply make a few comments, updating the previous discussion by taking into account the LHC searches, and a summary. 

As we are interested in MSSM Higgs masses below about 1 TeV for which the production rates are significant at the LHC, such decays occur only for sparticle masses below 500 GeV. This immediately excludes Higgs decays into pairs of squarks~\cite{Arhrib:1997nf}, for which the excluded masses are well above 1 TeV.  LHC searches also exclude sleptons with masses below 500 GeV; these have anyway  small couplings to Higgs bosons, except in the case of $\tilde \tau$'s at high $\tb$ values where the $b\bar b$ and $\tau \tau$ decays are strongly enhanced; the Higgs decay branching in these channels are then too small, even if they were kinematically possible.  In fact, only decays into charginos and neutralinos could  play a role and  affect significantly the Higgs branching ratios in the standard modes.  

Three conditions must be fulfilled in order to have significant rates for such decays, $H/A \to \chi^0_i \chi_j^0$ (with $i,j=1$--4), $H/A \to \chi^\pm_i \chi^\mp_j$ ($i,j=1,2$) and $H^\pm \to \chi^\pm_i \chi_j^0$  \cite{Tome2,Djouadi:1996mj,Djouadi:1995gv,Djouadi:1999xd}:  $i)$ light  $\chi$ states, $ m_{\chi} \lsim \frac12 M_\Phi$, but  not excluded by LHC data; $ii)$ significant $\Phi \chi \chi$ couplings, which are maximal when the $\chi$ states are mixtures of higgsinos and gauginos, $\mu \approx M_2$ and $iii)$ not enhanced standard-like Higgs decays and hence, not too low or too large  $\tb$ values. The maximal Higgs decay rates into $\chi$ states are obtained at moderate $\tb$ and when \underline{all} $\chi\chi$ channels are kinematically accessible. In this case, as a consequence of the unitarity of the diagonalizing $\chi$ mixing matrices, the sum of the Higgs partial widths is a constant and for $M_{\Phi} \gg 2m_\chi$ where phase space effects can  be neglected, it is simply given by 
 \cite{Djouadi:1996mj,Djouadi:1995gv}
\begin{eqnarray}
\label{eq:BR-inos}
{\rm BR}( \Phi \to \Sigma_{i,j} \chi_i \chi_j) = \frac{ \left( 1+\frac{1}{3}
\tan^2 \theta_W \right) M_W^2 }{ \left( 1+\frac{1}{3} \tan^2\theta_W \right) 
M_W^2 + \overline{m}_t^2 \cot^2 \beta + (\overline{m}_b^2 + \frac13 m^2_\tau) \tan^2 \beta }, 
\end{eqnarray}
where $\theta_W$ is the electroweak mixing angle and we included only the leading $t\bar{t}$, $b\bar{b}$ and $\tau \tau$ modes for the neutral and the $t\bar{b}$ and $\tau \nu$ modes for the charged Higgses in the total widths. 

\begin{figure}[!h]
\centering
\vspace*{-2mm}
\includegraphics[width=0.6\textwidth]{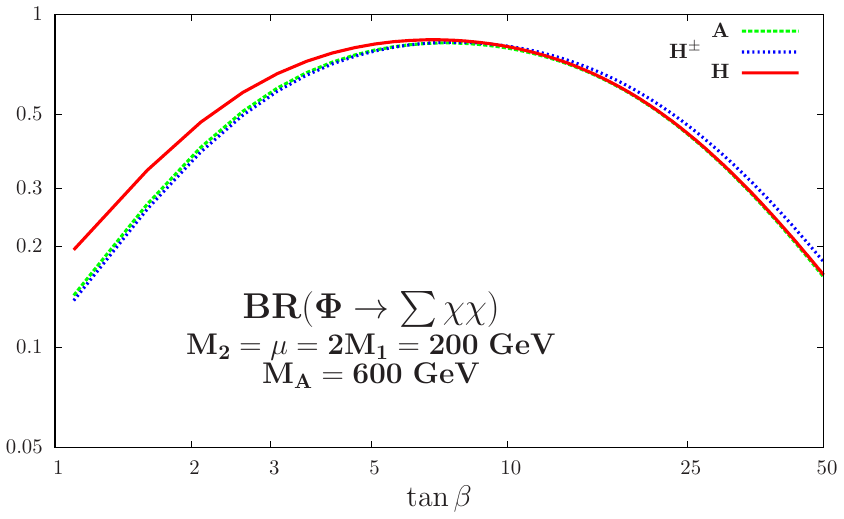}
\vspace*{-2mm}
\caption{The sum of the branching ratios for the decays of $H/A/H^\pm$ into charginos and neutralinos as a function of $\tb$ for $M_A=600$ GeV for $\mu=M_2=2M_1 =200$ GeV \cite{Tome2}.}
\label{Hchi}
\vspace*{-2mm}
\end{figure}

The sum of the $H/A/H^\pm$ branching ratios into all $\chi$s are shown in Fig.~\ref{Hchi} as a function of $\tb$ for $M_A=600$ GeV, setting $\mu=M_2 =200$ GeV and assuming that the bino and wino mass parameters are related by the unification condition $M_2 \approx 2M_1$. One can see that the rates for the three Higgs states are indeed similar and do not dominate at low nor at high $\tb$, being less than about 20\%  for $1 \lsim \tb \lsim 50$. In contrast, the $\chi \chi$ branching rations can be large for 
intermediate  $\tb$ values  when the Higgs couplings to top  (bottom) quarks are suppressed 
(not strongly enhanced) and reach the level of  $\approx 70\%$ 
at $\tb \approx 5$--7.

Nevertheless, this possibility is rather unlikely. First, low and comparable values of the wino and higgsino 
mass parameters that lead to light states are strongly constrained by direct searches at  the LHC,  
in particular in the process $q \bar q  \to \chi_1^\pm  \chi_2^0 \to WZ \chi_1^0 \chi_1^0 \to \ell \ell \ell 
+E_T^{\rm mis}$ which leads to clean trilepton events plus missing energy \cite{LHC-SUSY,trilep,trilep_2}. The choice  $\mu \! \approx \! M_2 \! \simeq \! M_1 \!=\!200\;$GeV made in the figure is for, instance, excluded. In fact, to evade the LHC bounds, one needs either to increase $\mu_2\! \approx\! M_2$ well above a few hundred GeV, which closes the phase space  or assume pure higgsino or gaugino states to suppress the trilepton signal as the $\chi$s do not couple to Higgs bosons.  Thus, in all cases, the SUSY decays should be suppressed and will not jeopardize the Higgs signals in the standard search channels. The situation is completely different at high Higgs masses  as will be discussed in chapter 4. 

\underline{Higgs decays to the (usually invisible) lightest supersymmetric particles}

A last word should be devoted to the possible SUSY decays of the lighter $h$ state. In the MSSM, because of the stringent LEP2 constraints, the only possible SUSY channel is  into pairs of the LSP neutralinos, $h \! \to\! \chi^0_1 \chi^0_1$. In models with $R$-parity conservation this channel is invisible and, as seen in \S 1.4,  is  tightly constrained by LHC data to have a rate  BR$_{\rm inv} \lsim 0.1$. For masses $m_{\tilde \chi^0_1} \! \lsim \! \frac12 M_h$  and  for not too large and comparable $M_1$ and $|\mu|$ values,  which gives a mixed higgsino--gaugino LSP  neutralino with significant couplings to the $h$ state, one can indeed  generate a branching ratio that satisfies the invisible Higgs constraint.  However, one should also cope with direct ino searches at the LHC and also, DM searches in direct detection in astroparticle experiments like XENON and LUX--ZEPLIN.   

\begin{figure}[h!]
\vspace*{-3mm}
\begin{center}
 \begin{tabular}{ll}
    \begin{minipage}{8cm}
     \includegraphics[width=0.9\textwidth]{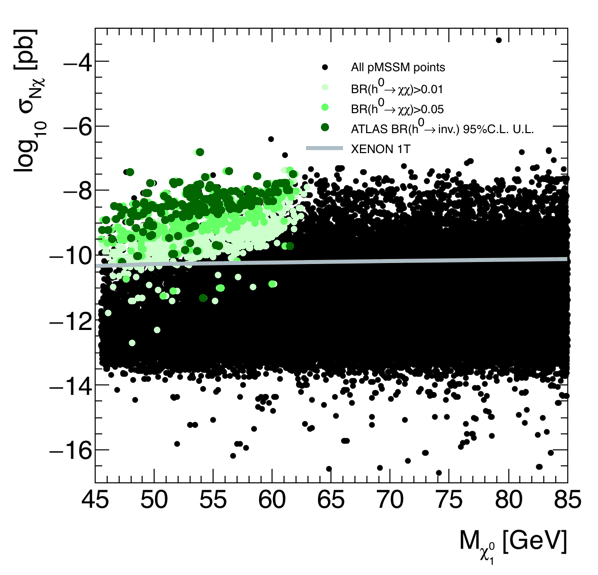}
     \end{minipage}
    & \hspace*{-.8cm} 
\begin{minipage}{8cm} 
\includegraphics[width=0.7\textwidth]{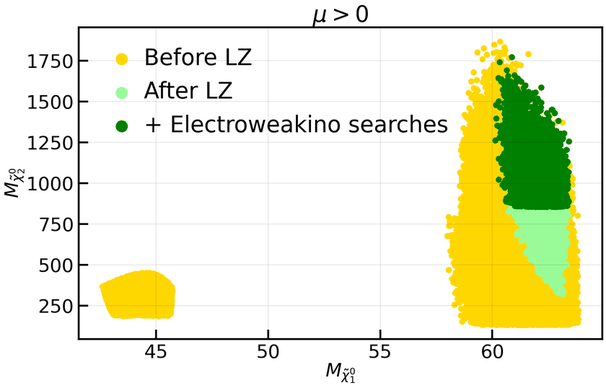}\\
    \includegraphics[width=0.7\textwidth]{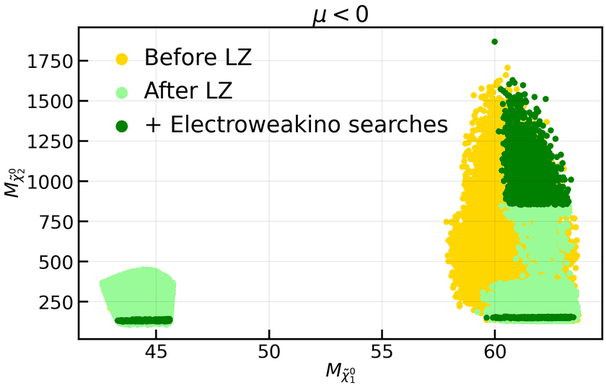}
\end{minipage}
\end{tabular}
  \end{center}
  \vspace*{-8mm}
\caption[]{Left panel: predicted spin-independent $\chi_1^0 N$ cross section on nucleons as a function of $m_{\chi^0_1}$, highlighting pMSSM points with sizable  $h \rightarrow \chi_1^0 \chi-1^0$ branching fractions \cite{Arbey}. Right panel: allowed $[m_{\chi_1^0}, m_{\chi_2^0}]$ parameter space for $\mu \! > \! 0$ (top) and $\mu\! <\! 0$ (bottom) satisfying the LEP, flavor and Higgs constraints, as well as relic density and direct DM constraints  (before and after LUX--ZEPLIN) and ino searches at the LHC (dark green) \cite{2207.06238}.}
\label{fig:DM-h}
\vspace*{-2mm}
\end{figure}

This is exemplified  in Figure~\ref{fig:DM-h} (left) which results from a scan of the pMSSM  and shows the impact of spin-independent $\chi N$ scattering cross section on nucleons in which invisible $h$ decays into neutralinos might occur,  while satisfying the correct cosmological relic density measured by the PLANCK satellite \cite{Planck}. These bounds  place stringent constraints on the $\chi$ mass and couplings. Another scan of the pMSSM \cite{2207.06238} superimposes constraints from LEP, flavor and Higgs measurements as well as direct DM detection, to direct $\chi$ searches at the LHC; shown in the central and right panels, the left regions in the  $[m_{\chi_1^0}, m_{\chi_2^0}]$ parameter space. As can be seen, only very small areas around $\frac12 M_Z$  and $\frac12 M_h$ are still allowed. 

In summary, one  can safely perform searches for the MSSM Higgs bosons, ignoring the impact of superparticles. The hMSSM, in this respect, is still an appropriate  approach. This said, one should of course pursue superparticle searches at the LHC.  

\underline{Conversely, MSSM Higgs bosons can be produced in the decays of heavier superparticles.} For instance, one could have $\chi_i\to\chi_j+h,H,A,H^\pm$~\cite{Gunion:1987yh,Djouadi:2001fa}, $\tilde t_2\to\tilde t_1h$ or in squark and gluino cascades~\cite{Datta:2001qs,Datta:2003iz}, or produced in association with light stops~\cite{Djouadi:1997xx,Djouadi:1999dg}.  While these processes, which have been discussed in \S II.2.3,  are unlikely at the $\sqrt s=14$ TeV LHC, they could be an important source of Higgs bosons at 100 TeV as it will be discussed in \S\ref{sec:FCChh-HeavyToHiggs}.

\clearpage
\subsubsection{Interference effects between signal and background}
\label{sec:SUSY-interference}

The production of the heavy MSSM Higgs bosons in the discussion of the previous section was implicitly assuming the narrow--width approximation in which the resonant Higgs signal is simply added to the background. However, this is not always justified: when the heavy Higgs boson is produced and decays through the same initial and final states as a large QCD background, the resonant and non--resonant amplitudes interfere, which can distort the line shape and change the signal rate, sometimes drastically~\cite{Dicus:1994bm,Djouadi:2016ack}. This is the case in the gluon--fusion production of the $H/A$ states with their decays into top quark pairs at low $\tb$, gluon-fusion into $WW, ZZ, hh$ pairs and $hZ$ final states also at low $\tan\beta$ as well as  neutral Higgs production in association with $b\bar b$ with $H/A\to b\bar b$ decays and charged Higgs production in $gg \to b \bar t H^+ \to t\bar t b \bar b$ at high $\tan \beta$ . 

We briefly review these processes in this subsection but before, let us make some general statement about interference effects and introduce a helpful parameterization.  In a process which has a resonant and a continuum parts,  the amplitude near the resonance can be written as the sum of a non--resonant part ${\cal N}(\hat s)$ and a Breit--Wigner term with residue $R$, and the line shape relative to the background takes a form described by Fano in the 1960s~\cite{Fano},
\beq
\frac{|{\cal A}|^2}{|{\cal N}|^2}=\left|1+\frac{\kappa}{\epsilon+i}\right|^2,\qquad \epsilon=\frac{\hat s-M_\Phi^2}{M_\Phi\Gamma_\Phi}\, ,\qquad \kappa=\frac{\cal R}{M_\Phi\Gamma_\Phi\,{\cal N}(M_\Phi^2)}\, ,
\label{eq:Fano-kappa}
\eeq
with $\Phi\!=\!H$ or $A$. The single complex parameter $\kappa$, the ratio of the resonant to the non--resonant amplitudes at the peak, controls the line shape~\cite{Djouadi:2026int}. Its modulus squared is the signal--to--background ratio at the peak, $|\kappa|^2=S/B$. Its real part generates an antisymmetric peak--dip structure, which largely cancels when integrated over the resonance region, while its imaginary part generates a symmetric contribution that changes the rate, by a relative amount $\delta=2\,{\rm Im}\,\kappa/|\kappa|^2$ compared to the signal. 

When $|\kappa|\gg1$, the interference is a small correction and the narrow--width approximation is adequate; when $|\kappa|$ is of order a few or less, the resonance is strongly distorted~\cite{Djouadi:2016ack,Djouadi:2019cbm}. An important consequence of unitarity is that, when the resonance decays dominantly into the final state of the process, as is the case for $H/A\to t\bar t$ at low $\tb$, the imaginary part is fixed, ${\rm Im}\,\kappa=-1$, so that the interference necessarily reduces the resonant rate, $\delta=-2/|\kappa|^2$, and the amplitude has an exact zero just above the resonance mass. In practice, the line shapes are also smeared by the experimental mass resolution, which partly washes out the antisymmetric peak--dip structure.

\underline{$gg\to H/A\to t\bar t$ at low $\tb$}. 

\begin{figure}[!ht]
\vspace*{-5mm}
 \centerline{
 \epsfig{file=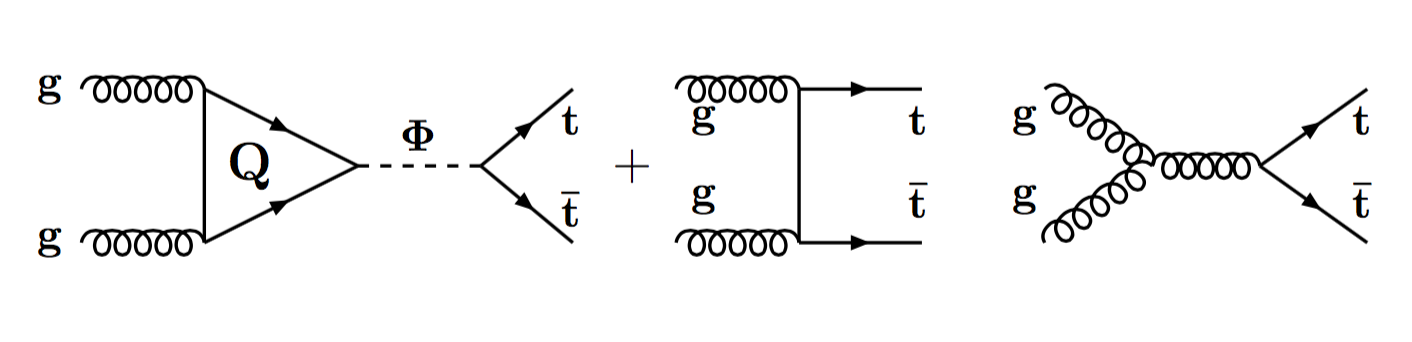,height=3cm,width=6.7cm} 
 \includegraphics[width=0.3\textwidth]{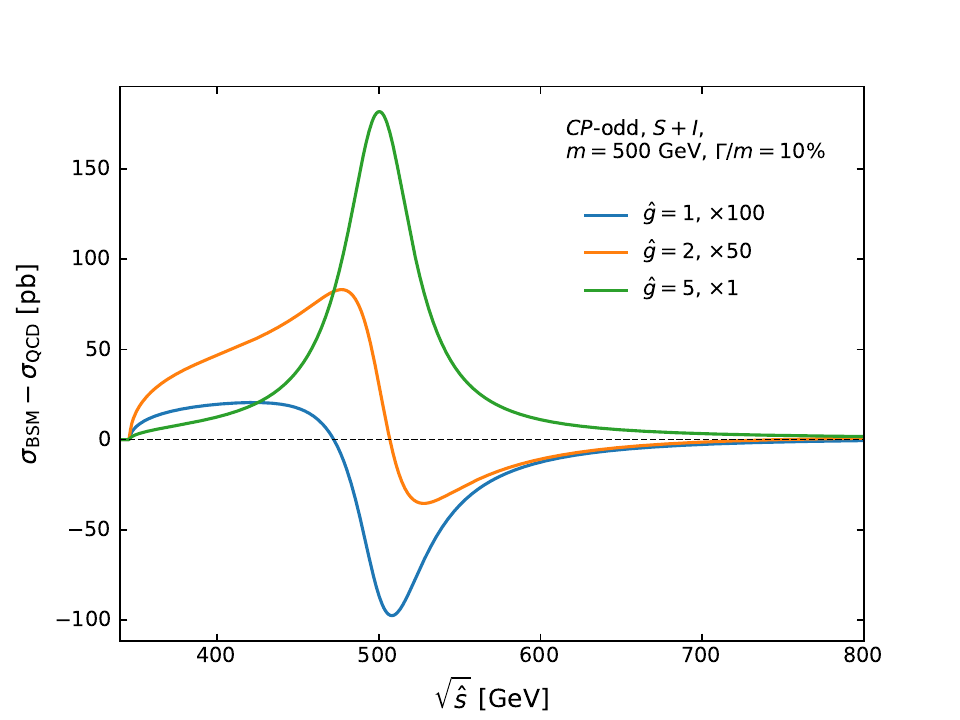}
 \includegraphics[width=0.3\textwidth]{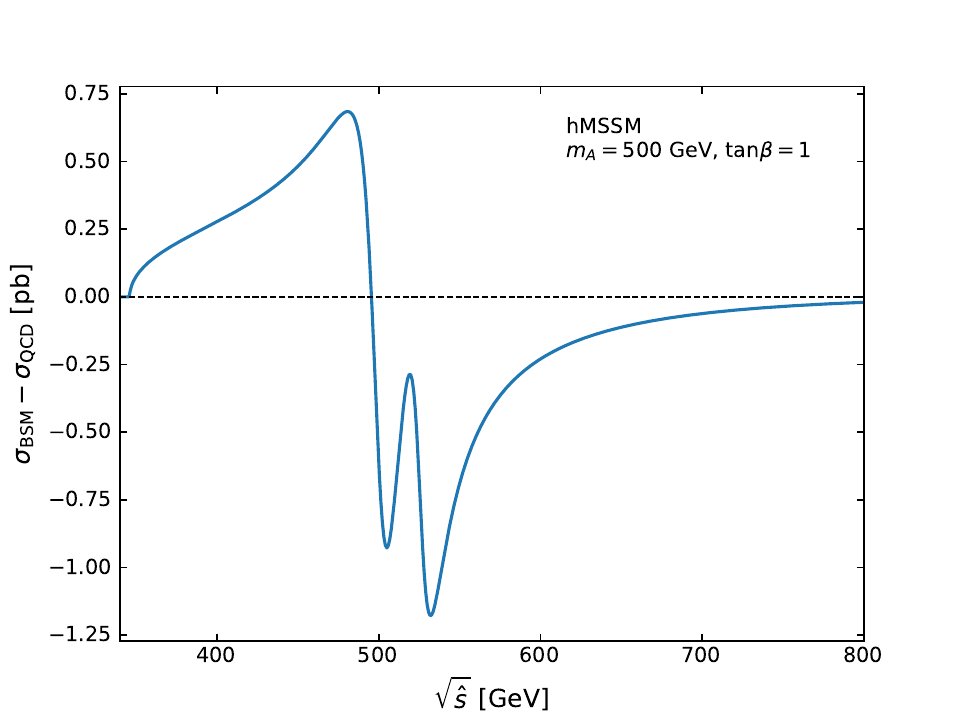} 
 }
 \vspace*{-2mm}
 \caption{Left: Feynman diagram for the $gg\to H/A \to t\bar t$ signal and the $gg \to t\bar t$ QCD background. Right panel: examples of parton-level cross sections for the sum of signal and interference for   a CP-even and CP-state with $\hat g=g_{\Phi tt}=1, M_\Phi=500$ GeV and three $\Gamma_\Phi/M_\Phi=5,10$ and 20\% (left) and in the hMSSM with $\tan \beta=1$ (right). From Ref.~\cite{Djouadi:2019cbm}.  } 
\label{fig:Inter-tt}
\vspace*{-5mm}
 \end{figure}

For $\tb\lsim3$ and masses above the $t\bar t$ threshold, the heavy neutral Higgs bosons produced in the loop induced  $gg\to H/A$ process, decay almost exclusively into top quark pairs, and their total width to mass ratios are of several percent. The $gg\to H/A\to t\bar t$ signal then interferes strongly with the huge QCD background $gg\to t\bar t$, see Fig.~\ref{fig:Inter-tt} (left). This  leads to a special feature that was pointed out long ago~\cite{Dicus:1994bm} and revived recently \cite{Djouadi:2016ack,Djouadi:2019cbm}: as the signal--to--background ratio is small, $|\kappa| ={\cal O}(1)$, and the expected peak in the $t\bar t$ invariant mass distribution is replaced by a peak--dip structure or even by a pure dip; Fig.~\ref{fig:Inter-tt}  (right) shows examples of partonic cross sections for the sum of signal and  interference.  

\begin{figure}[!h]
\vspace*{-5mm}
\centering
\includegraphics[height=0.351\textwidth]{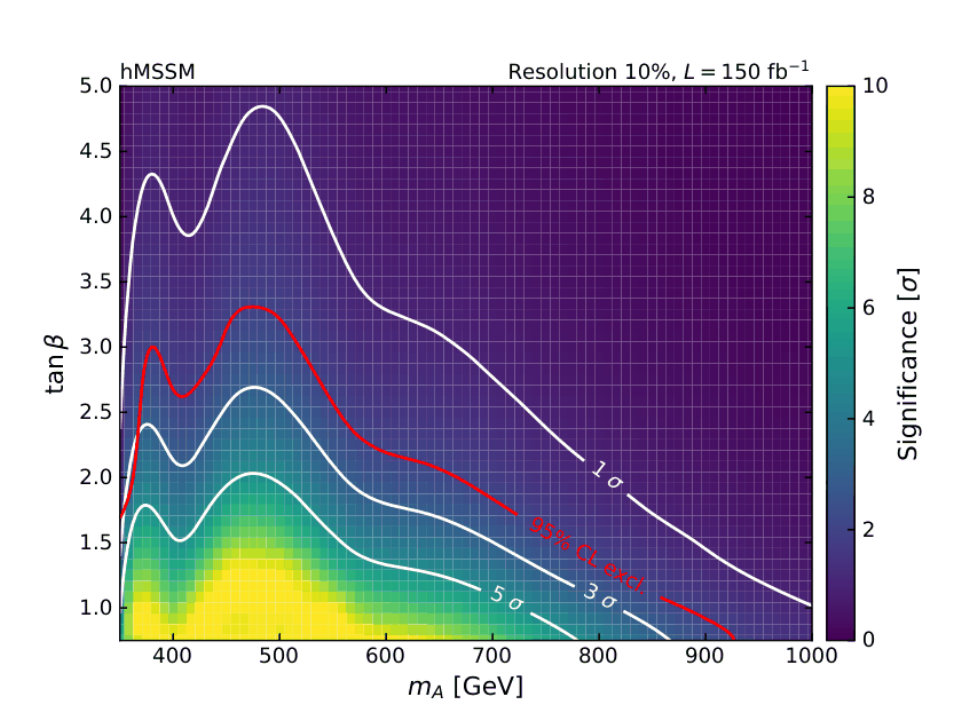}\hspace*{0.025\textwidth}\includegraphics[height=0.351\textwidth]{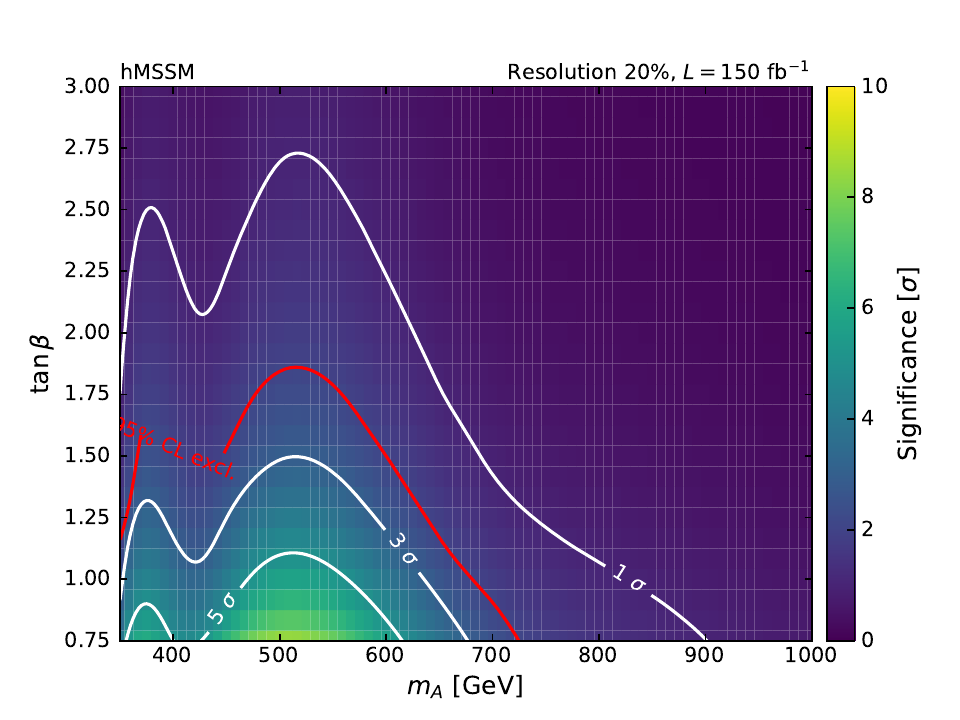}
\vspace*{-2mm}
\caption{Expected significance and 95\%CL exclusion potential of the $gg\to H/A\to t\bar t$ searches, including the interference with the QCD background, in the hMSSM $[M_A,\tb]$ plane with 150 fb$^{-1}$ of data at 13 TeV, for an $m_{t\bar t}$ resolution of 10\% (left) and 20\% (right): the color code gives the significance, with the $1\sigma$, $3\sigma$ and $5\sigma$ contours (white) and the 95\%CL exclusion contour (red dashed); significances above $10\sigma$ are clipped~\cite{Djouadi:2019cbm}.}
\label{fig:interf-ttbar}
\vspace*{-2mm}
\end{figure}

The interference has been studied in detail, including realistic estimates of the detection efficiency and of the $m_{t\bar t}$ resolution, for the MSSM (and for other extensions, see later) \cite{Djouadi:2019cbm}. The predicted significance and exclusion potential in the hMSSM $[M_A,\tb]$ plane for 150 fb$^{-1}$ of data at 13 TeV are shown in Fig.~\ref{fig:interf-ttbar}, for $m_{t\bar t}$ resolutions of 10\%: despite the strong distortion of the signal, the 95\%CL exclusion would reach $\tb\approx3$ for $M_A\approx500$ GeV and extend up to $M_A\approx850$ GeV for $\tb\approx1$. The effect of the resolution is very important as, with a 20\%, the exclusion would be limited to $\tb\lsim 2$ and $M_A\lsim700$ GeV only. 

Near the $t\bar t$ threshold, a further complication arises from the formation of the toponium bound state recently observed by CMS \cite{CMS:2025toponium}: a pseudoscalar $A$ boson with $M_A\approx350$--400 GeV necessarily interferes with the $\eta_t$ state, since both live in the color--singlet ${}^1S_0$ channel. With the Coulomb--enhanced width, $|\kappa|\approx1.5$--1.7 for $M_A=350$--380 GeV, so that the $A$ resonance is completely distorted, the toponium peak is enhanced, and the threshold excess observed by CMS is not the sum of the toponium and $A$ contributions~\cite{Djouadi:2024lyv,Djouadi:2026topo}. ATLAS \cite{ATLAS:2024vxm} and CMS \cite{CMS:2019pzc} have started to include these interference effects as will be seen later. 

\underline{$gg\to H\to WW,ZZ,hh$ and $gg\to A\to Zh$ at low $\tb$}. 

The searches for the heavy Higgs bosons in the bosonic channels $H\to WW,ZZ$, $H\to hh$ and $A\to Zh$, which are also important at low $\tb$ and not far from the $t\bar t$ threshold, have also been interpreted without interference. A recent study, performed at LO with the exact top--quark mass dependence and with the longitudinal $VV$ and $Zh$ amplitudes obtained from the Goldstone--boson equivalence theorem, has shown that the lineshapes in these channels might be important are again governed by the parameter $\kappa$ of eq.~(\ref{eq:Fano-kappa})~\cite{Djouadi:2026int}.

\begin{figure}[!h]
\vspace*{-5mm}
\centering
\includegraphics[scale=0.52,width=\textwidth]{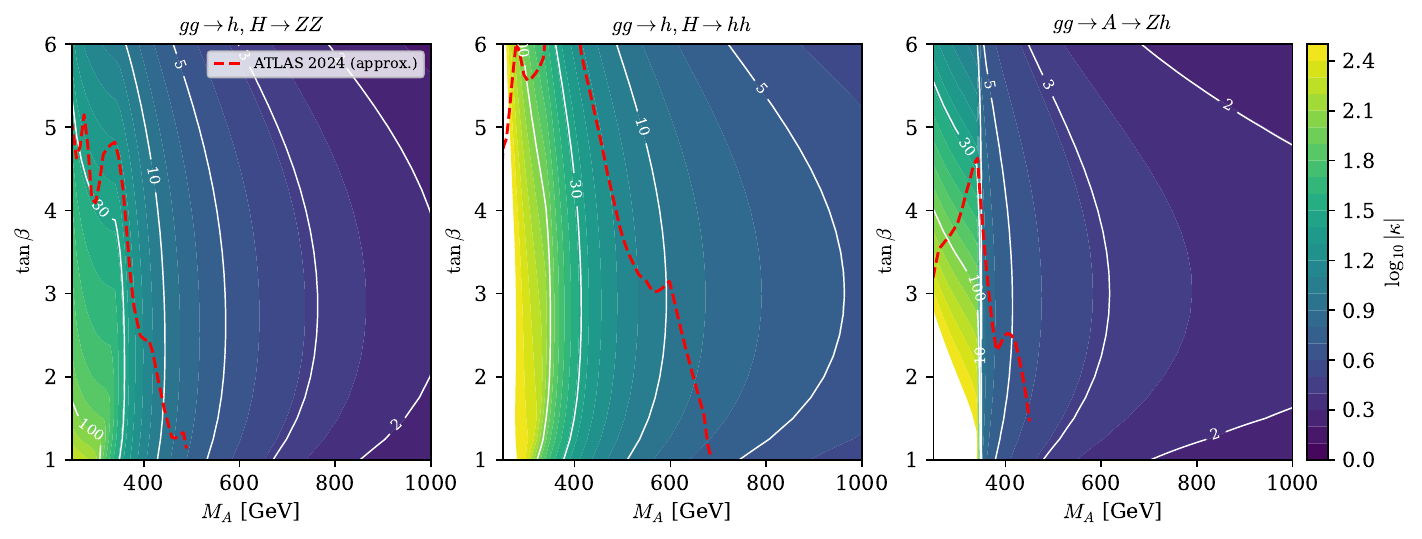}
\vspace*{-5mm}
\caption{The interference parameter $|\kappa|$ in the hMSSM $[M_A,\tb]$ plane for the $gg\to ZZ$, $hh$ (the $WW$ channel is similar to $ZZ$) and $gg \to Zh$ channels, with the observed ATLAS exclusion boundaries in 20024 (red dashed lines) \cite{Djouadi:2026int}.}
\label{fig:interf-VV}
\vspace*{-5mm}
\end{figure}

 Because the $H$ and $A$ bosons couple weakly to these final states, while their widths are dominated by the decays into top quarks, $|\kappa|$ drops to values of a few for masses of 0.5--1 TeV, even though the total widths remain at the percent level, as shown in Fig.~\ref{fig:interf-VV} for the $ZZ$ (the $WW$ case is similar), $hh$ and $Zh$ channels, together with the observed ATLAS exclusion boundaries of 2024 \cite{ATLAS:2024itc}. The interference then increases the signal rates by up to several tens of percent and distorts the line shapes.  For the present Run~II exclusion limits, the net effect is rather modest, except at the high--mass end of the $H\to hh$ contour, but it becomes important for the larger Higgs masses that will be probed with a larger amount of data~\cite{Djouadi:2026int}.

\begin{figure}[!h]
\centering
\includegraphics[scale=0.52,width=\textwidth]{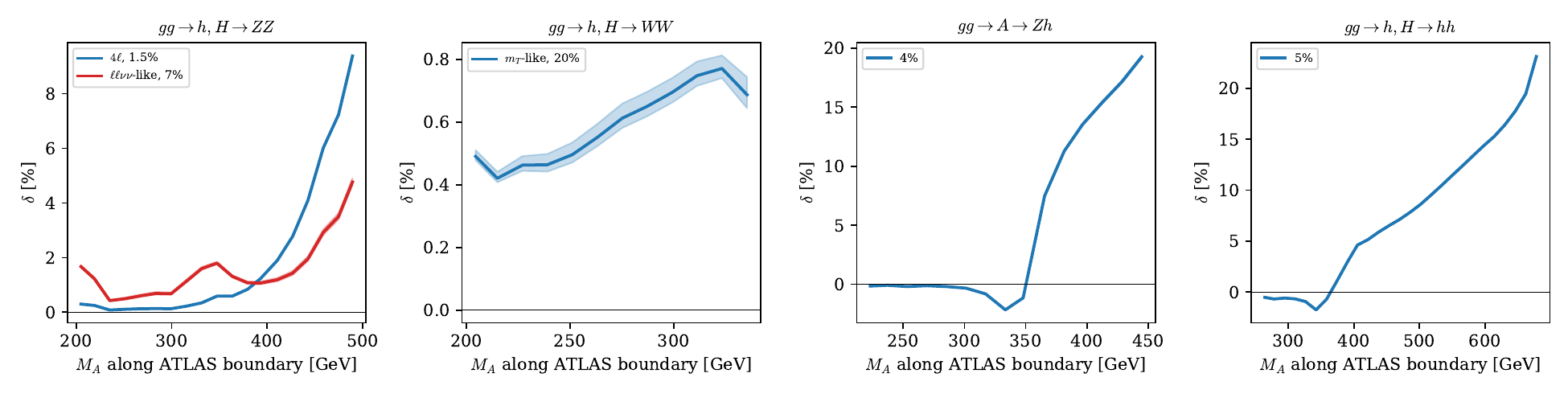}
\caption{Changes of the fitted signal strengths due to the interference with background with the observed ATLAS exclusion limits for $H\!\to\! ZZ$ (for two mass resolutions), $H\!\to\! WW$, $A\!\to\! Zh$ and $H\!\to\! hh$ (in which there is a small continuum contributions from $h$)~\cite{Djouadi:2026int}.}
\label{fig:interf-VV-bound}
\end{figure}

\underline{$gg \to b\bar bH/A\to b\bar bb\bar b$ and $gg \to tbH^\pm \to t\bar t b\bar t$ at high $\tb$}. 

At large $\tb$, the heavy neutral Higgs bosons are produced in association with $b$ quarks and decay predominantly into $b\bar b$ pairs, and their widths grow like $\tan^2\beta$, reaching a few percent of their masses. For the neutral Higgs case,  a preliminary study of the interference in this regime~\cite{Djouadi:2026highTB} shows that the $\tau^+\tau^-$ channel, which dominates the present exclusion, is safe, as the interfering background has a different initial state or opposite $\tau$ helicities. The situation is different in the $b\bar bb\bar b$ and $t\bar tb\bar b$ channels which require a dedicated calculation.

\begin{figure}[!h]
\vspace*{-3mm}
\centering
\includegraphics[width=0.95\textwidth]{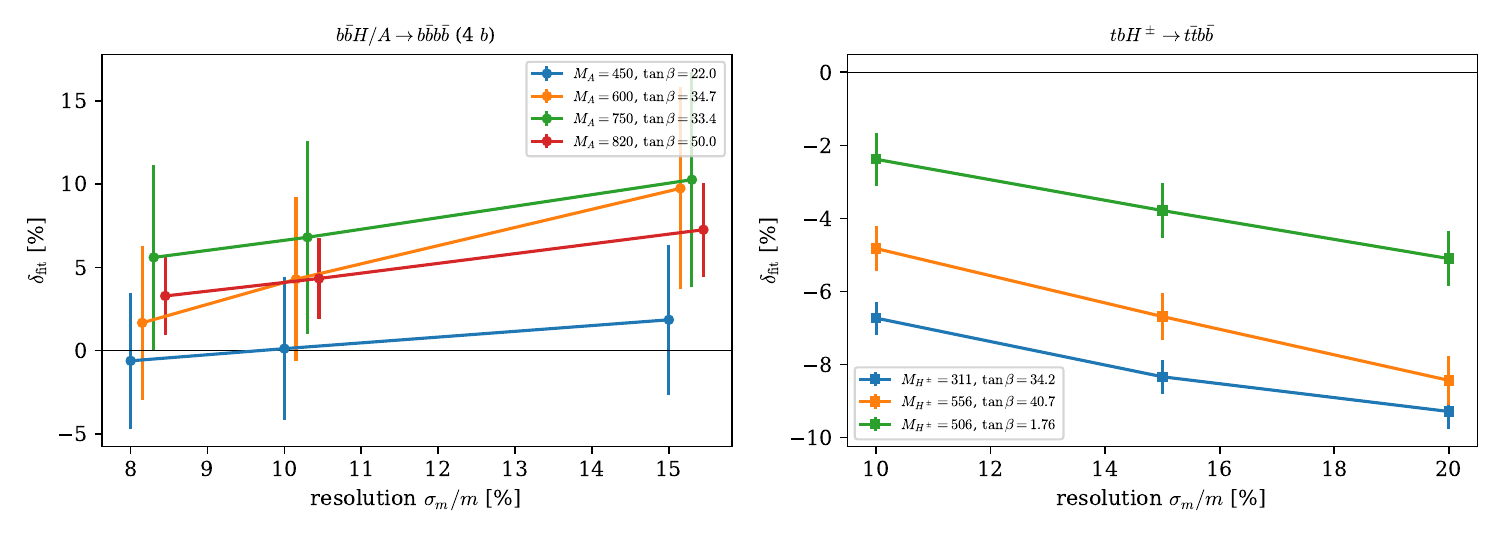}
\vspace*{-2mm}
\caption{Change of the fitted signal yield due to the interference as a function of the mass resolution, for benchmark points on the present ATLAS exclusion boundaries: $b\bar bH/A\to b\bar bb\bar b$ with four $b$ quarks (left) and $tbH^\pm\to t\bar tb\bar b$ (right)~\cite{Djouadi:2026highTB} (preliminary).}
\label{fig:interf-highTB}
\vspace*{-3mm}
\end{figure}

In the $b\bar bb\bar b$ final state, the interference with the QCD four--$b$ production is not suppressed by the width: it proceeds through diagrams in which the resonant $b$ and $\bar b$ quarks belong to different  quark lines, and gives $\kappa\approx -10\pm1$, almost independently of $M_A$ and $\tb$, with an imaginary part compatible with zero. The interference is thus almost purely antisymmetric, with an excess below the resonance and a deficit above it of about 10\% of the signal within two widths of the peak, and a downward shift of the apparent mass by about 1\%. After smearing by the resolution, the change of the fitted signal yield is positive and grows with the resolution and with $\Gamma_Phi/M_\Phi$, from 0 to $+7\%$ for a 10\% resolution up to about $+10\%$ for 15\%, as shown in Fig.~\ref{fig:interf-highTB} (left) for four benchmark points on the 2024 ATLAS exclusion limit \cite{ATLAS:2024itc}. As the signal scales as $\tan^2\beta$, the exclusion contour moves toward smaller $\tb$ by up to $\approx\! 1$  unit at $M_A \simeq 600$--800 GeV and $\approx\! 2$  units at $M_A=1$ TeV~\cite{Djouadi:2026highTB}.

In the $t\bar tb\bar b$ final state of the charged Higgs searches, the situation is different. The resonant interference with the QCD $t\bar tb\bar b$ background is small, $|\kappa|\simeq25$--40, amounting to only 1--3\% of the signal near the peak, with a negligible mass shift. There is, however, a broad destructive interference spread over the whole mass window, mostly far from the peak, which amounts to $\sim 10$--15\% of the signal; it originates from the off--shell and $t$--channel $H^\pm$ amplitudes and from the wrong $tb$ pairing reconstruction, interfering with the large QCD continuum. In a template fit with a fixed background, it reduces the fitted signal by up to 10\%, the effect increasing with the mass resolution, as shown in Fig.~\ref{fig:interf-highTB} (right) for three benchmarks. At high $\tb\! \approx \!40$, a reduction of about 7\% moves the exclusion boundary up by $\Delta \! \tb\! \approx\!+\!1.5$, i.e. the limit becomes weaker, while at low $\tb$ the shift is negligible~\cite{Djouadi:2026highTB}.

These shifts of the exclusion limits are small compared to the present systematic uncertainties with $S/B \approx$ a few \% and they lie in regions already excluded by the $H/A\to\tau\tau$ and $H^\pm\to\tau\nu$ limits. They should nevertheless be taken into account in future searches.

{In summary:} these examples show that the interference between the heavy Higgs signals and the QCD backgrounds is not a small correction in several of the most important search channels of the MSSM Higgs bosons, in particular at low $\tb$, where the $H/A$ states are broad and couple weakly to the final states other than $t\bar t$, and in the $b\bar bb\bar b$ channel at high $\tb$. Its effects grow with the Higgs masses and will be crucial for the interpretation of the searches in the future. The experiments have started to take them into account, in particular in the searches for $H/A\to t\bar t$ resonances, which are performed with the full signal--plus--interference line shapes~\cite{ATLAS:2017snw,CMS:2019pzc,ATLAS:2024vxm}, and a consistent treatment of the interference in the other channels, in which it is so far neglected, would be welcome.


\clearpage
\subsection{Constraints from the LHC}
\label{sec:SUSY-LHC}


The searches for the heavy MSSM Higgs bosons have been performed by the ATLAS and CMS collaborations in all the channels discussed in the previous sections, and it is clear that here the lead should be left to the experiments, which have presented their numerous and thorough analyses in very detailed reports. In particular, the ATLAS collaboration has summarized its searches for additional scalars and exotic Higgs decays with the full Run~II data in a Physics Reports review~\cite{ATLAS:2024itc}, in which all the relevant signatures, in the main and in the more exotic channels, are discussed and the results are given channel by channel. We will have little to add to this, and our task is to summarize this ``jungle of results'' in a simple way. Fortunately, ATLAS has also provided a summary of the most important Higgs searches interpreted in the hMSSM~\cite{ATL-PHYS-PUB-2025-042}. 

CMS has not produced a similar summary, and one has to go through the numerous papers\footnote{Between the beginning of 2012 and November 2026, CMS has published 266 papers with ``Higgs'' in the title, a number that increases to 855 when the papers that did not appear in journals are included; for ATLAS, these numbers are 283 and 768, respectively.} in which the individual searches have been performed. In the following, we do not separate the two experiments but follow the history of the searches: we first summarize the results obtained with the Run~I data and the first Run~II data collected in 2015--2016 (about 36 fb$^{-1}$), in which CMS in particular has interpreted many searches in the hMSSM, first at high and then at low $\tb$ values; we then discuss the improvements brought by the full Run~II data and conclude with the ATLAS summary of all the channels in the hMSSM.

\underline{The high $\tb$ region with the neutral Higgs bosons}. 

\begin{figure}[!h]
\centering
\includegraphics[height=0.33\textwidth]{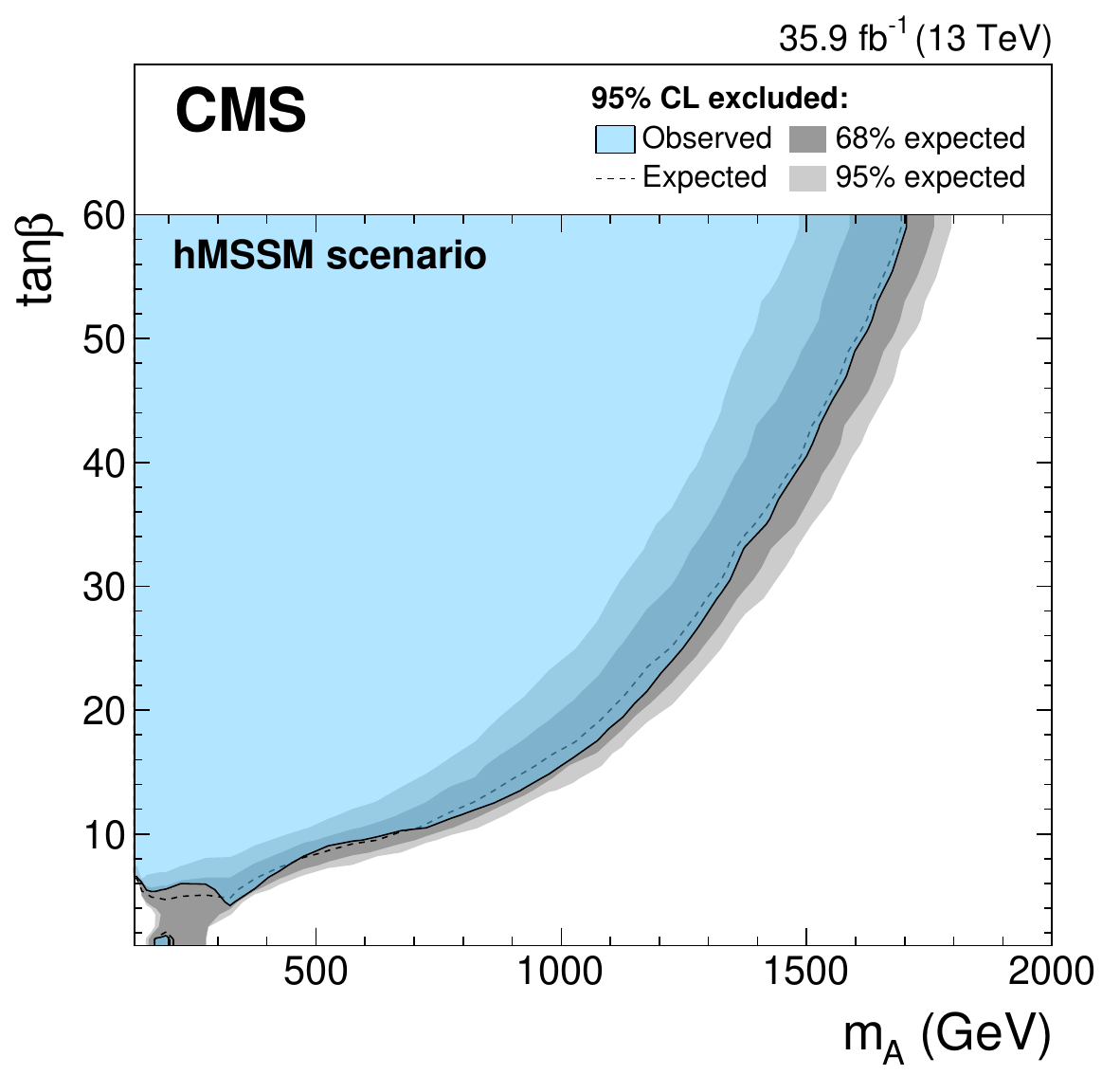}
\includegraphics[height=0.33\textwidth]{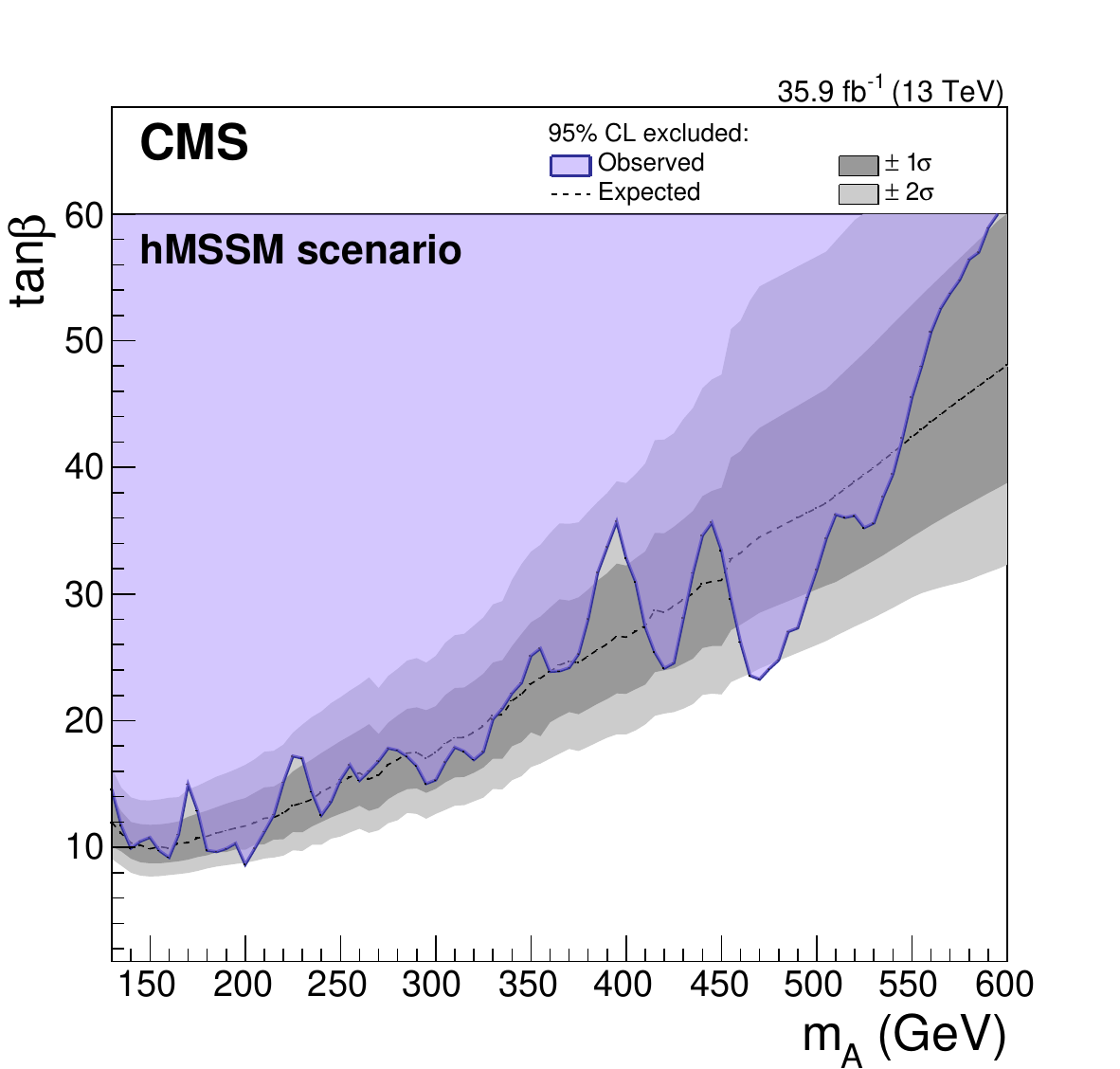}
\includegraphics[height=0.33\textwidth]{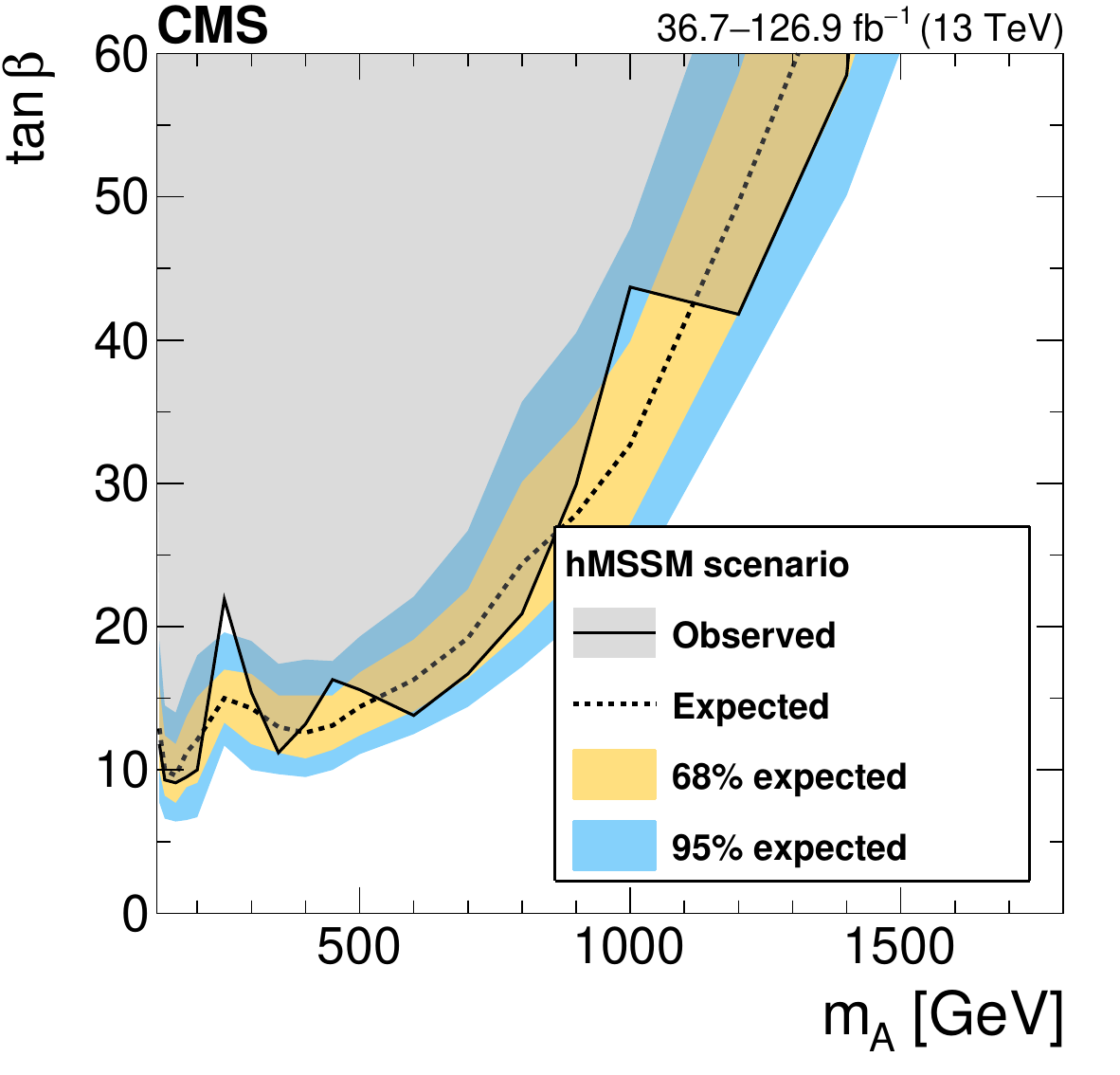}
\caption{Regions of the hMSSM $[M_A,\tb]$ plane excluded at 95\%CL by the CMS searches for $H/A\to\tau^+\tau^-$ (left)~\cite{CMS:2018rmh} and $H/A\to\mu^+\mu^-$ (center)~\cite{CMS:2019mij} with 35.9 fb$^{-1}$ of data at 13 TeV, and for $b(b)H/A\to b(b)b\bar b$ with the full Run~II data (right)~\cite{CMS:2025frm}.}
\label{fig:MSSM-highTB-1}
\vspace*{-4mm}
\end{figure}

At high $\tb$, the neutral heavy Higgs bosons are produced mainly in association with $b$ quarks and, at lower $\tb$ values, in gluon fusion, and they decay into $b\bar b$ and $\tau^+\tau^-$ pairs with branching ratios of about 90\% and 10\%, respectively. The $\tau\tau$ final state, with one or both $\tau$ leptons decaying hadronically, provides the best compromise between signal rate and background and is the most sensitive channel in this regime. The CMS analysis of the 2016 data, 35.9 fb$^{-1}$ at 13 TeV, which considers both production modes, the $b$--associated one through dedicated event categories with $b$--tagged jets, excludes in the hMSSM the region $\tb\gsim6$--8 for $M_A\approx250$--500 GeV, $\tb\gsim20$ for $M_A\approx1$ TeV and $\tb\gsim40$ for $M_A\approx1.5$ TeV, the excluded region reaching $M_A\approx1.6$--1.7 TeV for $\tb=60$~\cite{CMS:2018rmh}, as shown in the left panel of Fig.~\ref{fig:MSSM-highTB-1}. The decay into muon pairs is suppressed by the factor $m_\mu^2/m_\tau^2\approx1/280$, but it is very clean and allows for an excellent mass resolution, so that the almost degenerate $H$ and $A$ states appear as a single narrow peak. 

The CMS search with the same data~\cite{CMS:2019mij} excludes the region $\tb\gsim10$--15 for $M_A=130$--200 GeV and $\tb\gsim25$--40 for $M_A=400$--600 GeV (central panel), providing an independent check of the $\tau\tau$ results. Finally, the dominant decay into $b\bar b$ pairs can be exploited when the Higgs bosons are produced with one or two $b$ quarks, the final states with three or four $b$--jets being difficult because of the trigger thresholds and of the large QCD multijet background. The CMS search in this channel, which has been updated with the full Run~II data~\cite{CMS:2025frm}, excludes $\tb\gsim15$--20 for $M_A\approx300$--500 GeV, rising to about 40 for 1 TeV (right panel); this region is also covered by the $\tau\tau$ searches, but the $b\bar b$ channel directly probes the bottom Yukawa coupling of the heavy states and is the most sensitive one in models with suppressed $\tau$ couplings.

\underline{Constraints on the charged Higgs boson.}

\begin{figure}[!h]
\centering
\vspace*{-2mm}
\includegraphics[height=0.46\textwidth]{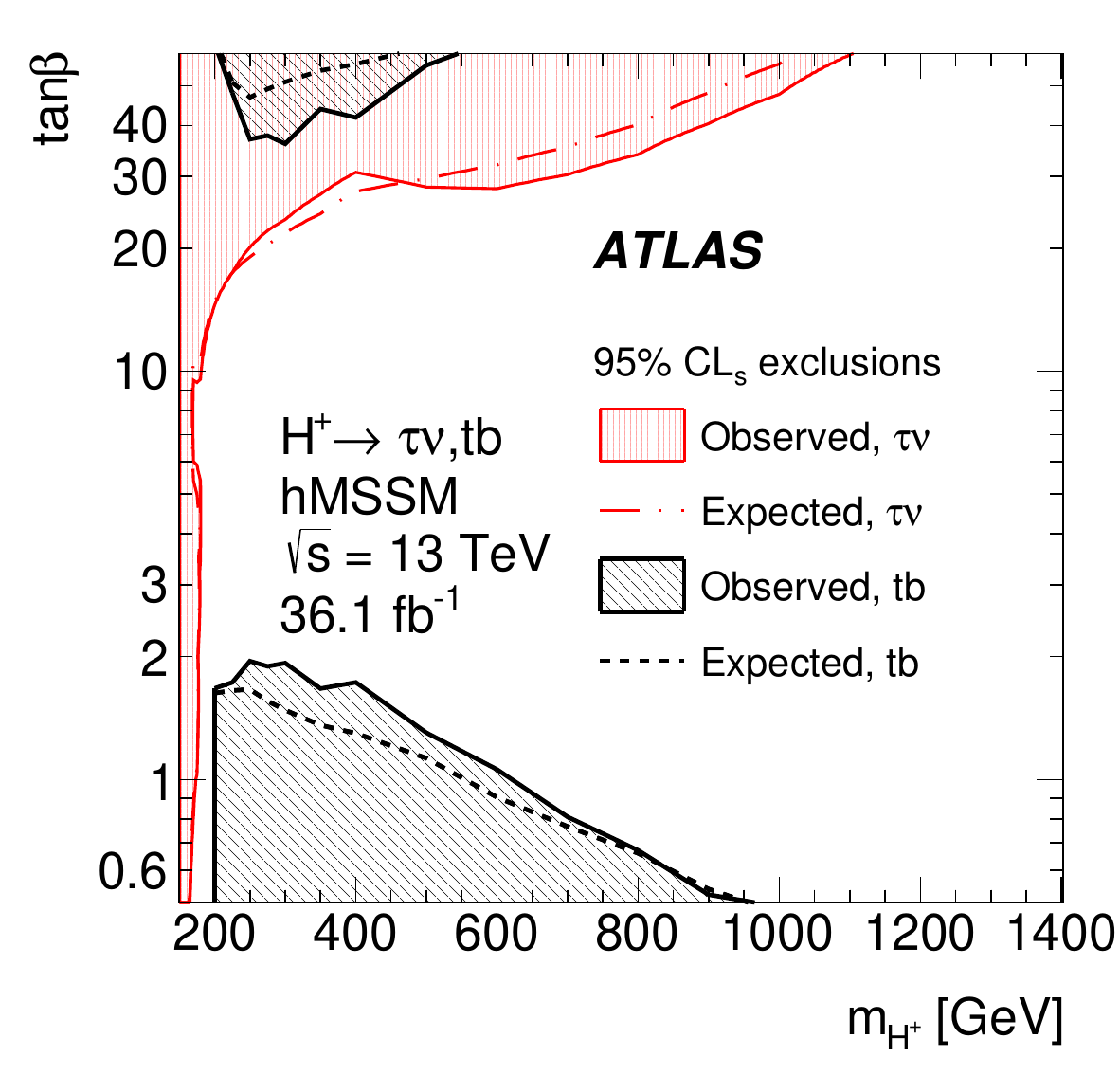}\hspace*{0.025\textwidth}\includegraphics[height=0.46\textwidth]{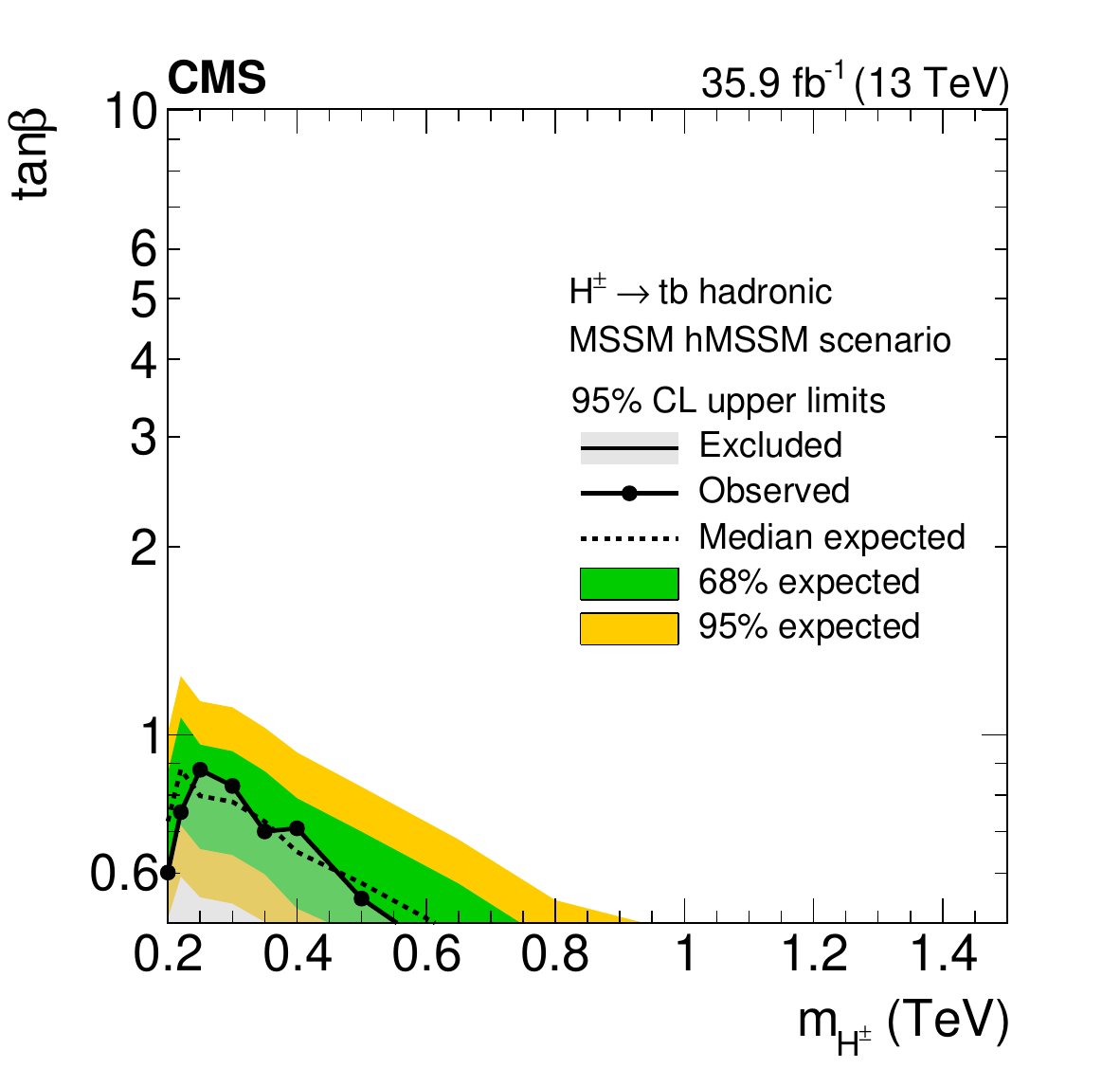}
\vspace*{-1mm}
\caption{Left: regions of the hMSSM $[M_{H^\pm},\tb]$ plane excluded at 95\%CL by the ATLAS searches for $H^\pm\to\tau\nu$ (red) and $H^\pm\to tb$ (gray) with 36.1 fb$^{-1}$~\cite{ATLAS:2018Htaunu36,ATLAS:2018Htb36}. Right: excluded region from the CMS search for $tbH^\pm\to tb\,tb$ with 35.9 fb$^{-1}$~\cite{CMS:2020imj}.}
\label{fig:MSSM-Hpm-1}
\vspace*{-3mm}
\end{figure}

 The charged Higgs bosons are produced mainly in association with top and bottom quarks, $pp\to tbH^\pm$, and decay into $\tau\nu$ pairs, the most sensitive channel at high $\tb$, or into $tb$ pairs, which dominate for $M_{H^\pm}>m_t+m_b$ and are relevant at both low and high $\tb$, as the $H^\pm tb$ coupling is enhanced in both regimes. The ATLAS searches with 36 fb$^{-1}$ of data, interpreted in the hMSSM, are shown in the left panel of Fig.~\ref{fig:MSSM-Hpm-1}~\cite{ATLAS:2018Htaunu36,ATLAS:2018Htb36}: the $H^\pm\to\tau\nu$ channel excludes the region $\tb\gsim20$--40 for charged Higgs masses up to about 1.1 TeV, while the $H^\pm\to tb$ channel excludes a small region at very high $\tb$ and low masses and, more importantly, the region $\tb\lsim1.5$--2 for masses up to about 900 GeV. A similar low $\tb$ region, $\tb\lsim0.6$--1 for $M_{H^\pm}\approx200$--400 GeV, is excluded by the CMS search for $tbH^\pm\to tb\,tb$ in the all--hadronic final state, combined with the leptonic ones, with the same amount of data~\cite{CMS:2020imj}, as shown in the right panel. These searches thus provide a smooth transition from the high to the low $\tb$ regions.

\underline{The low $\tb$ region with the early Run~II data}. 

\begin{figure}[!h]
\vspace*{-1mm}
\centering
\includegraphics[height=0.44\textwidth]{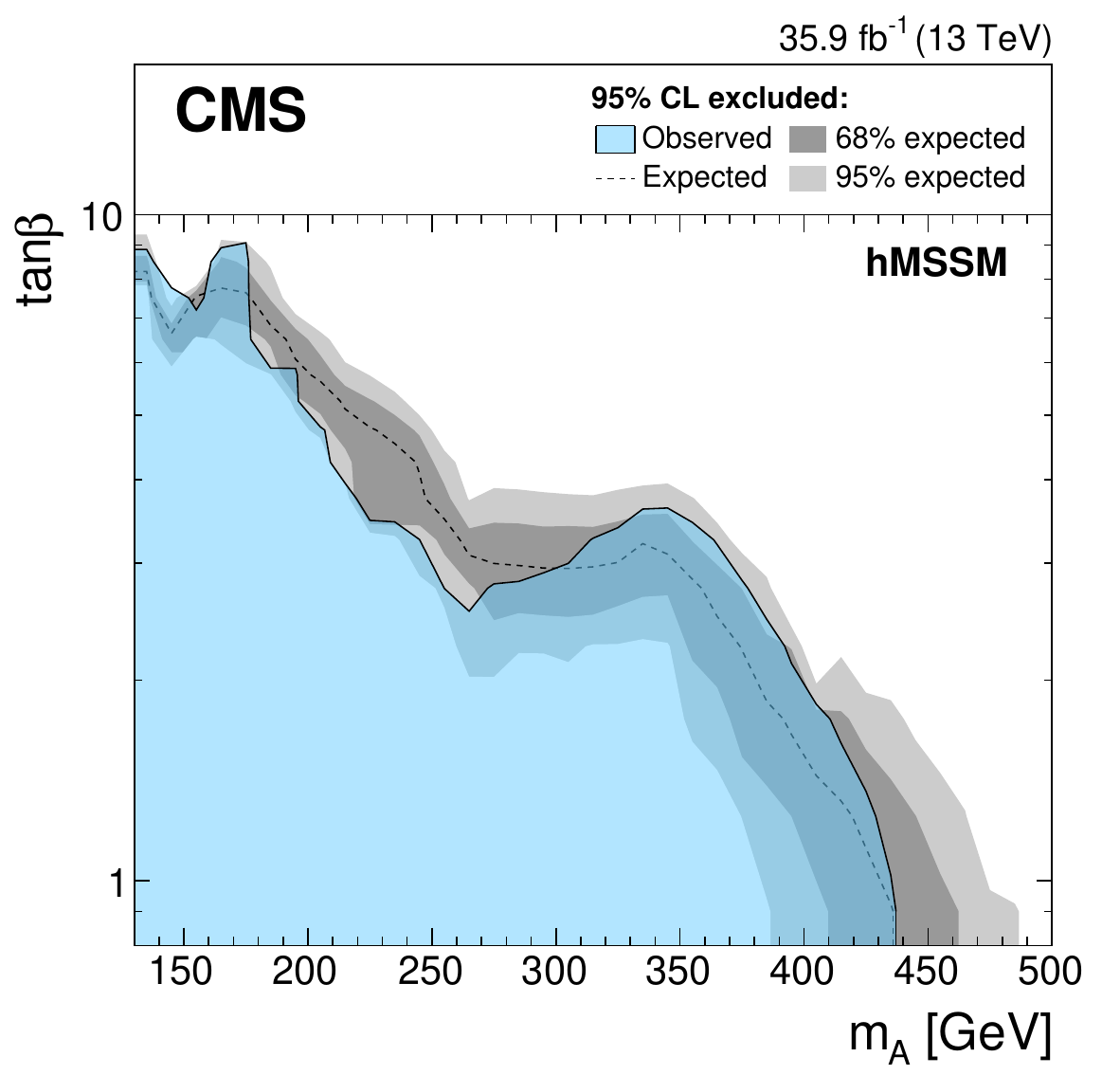}\hspace*{0.025\textwidth}\includegraphics[height=0.44\textwidth]{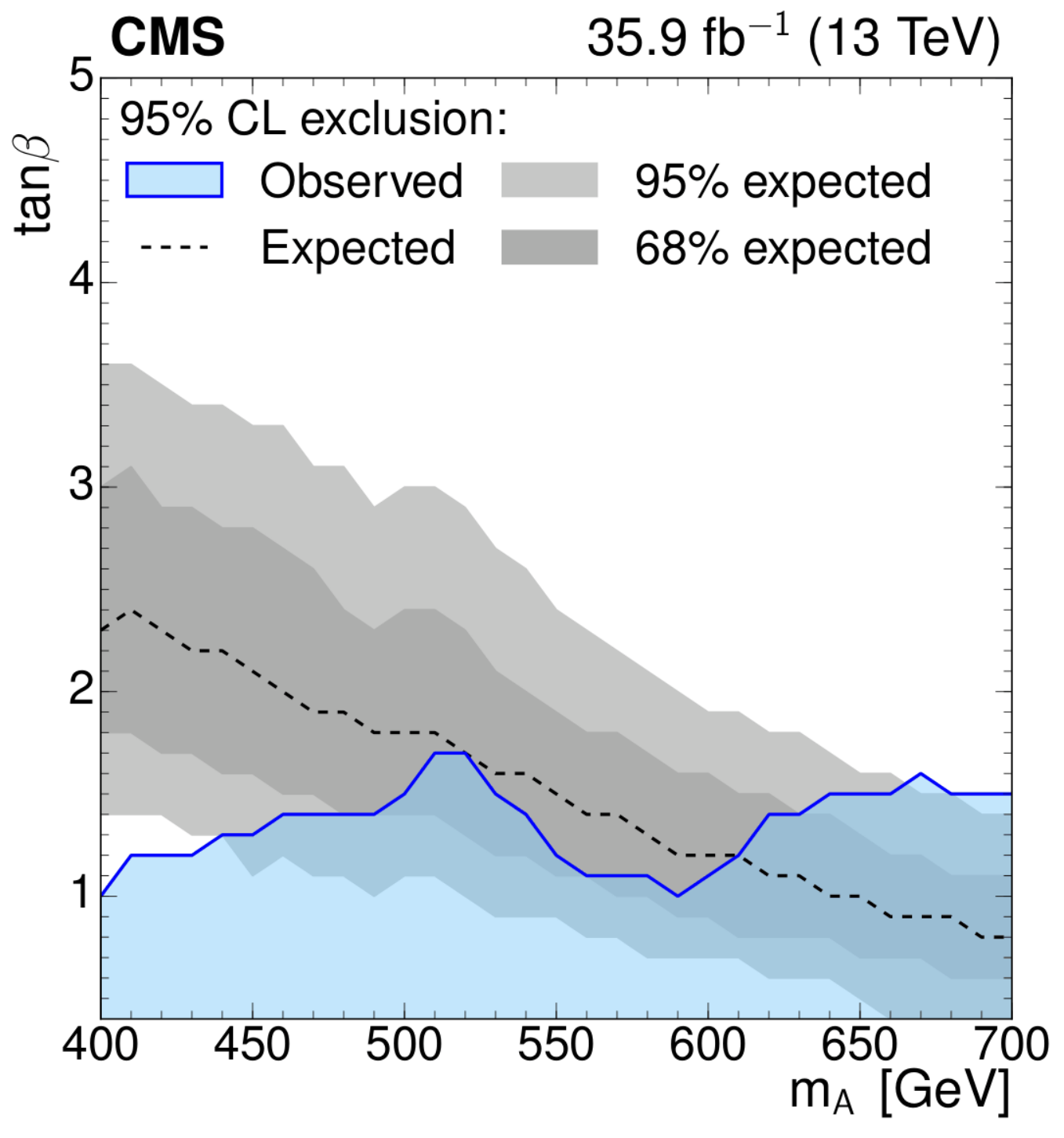}
\caption{Regions of the hMSSM $[M_A,\tb]$ plane excluded at 95\%CL by the CMS searches for $H\to WW$ (left)~\cite{CMS:2019bnu} and for $H/A\to t\bar t$, including the interference with the QCD background (right)~\cite{CMS:2019pzc}, with 35.9 fb$^{-1}$ of data at 13 TeV.}
\label{fig:MSSM-lowTB-1}
\vspace*{-2mm}
\end{figure}

At low $\tb$, the heavy neutral Higgs bosons decay mostly into heavy SM particles. Below the $t\bar t$ threshold, the CP--even $H$ boson can decay into gauge boson pairs with sizable branching ratios, although its couplings to $W$ and $Z$ bosons are suppressed close to the decoupling limit. The CMS search for $H\to WW$ with the 2016 data~\cite{CMS:2019bnu}, which includes the interference with the SM background, excludes in the hMSSM the region $\tb\lsim3$--4 for $M_A$ up to about 350 GeV, and up to $\tb\approx8$ near 150 GeV, as shown in the left panel of Fig.~\ref{fig:MSSM-lowTB-1}. Above the $t\bar t$ threshold, the neutral heavy Higgs bosons decay almost exclusively into top quark pairs, and the interference with the QCD background, discussed in \S\ref{sec:SUSY-interference}, distorts the signal into a peak--dip structure. The CMS search with the same data, which takes this interference into account~\cite{CMS:2019pzc}, excludes the region $\tb\lsim1$--1.5 for $M_A$ between 400 and 700 GeV (right panel); a moderate signal--like deviation compatible with an $A$ boson with a mass of 400 GeV was observed, with a global significance of $1.9\sigma$, which is now understood to be related to the $t\bar t$ threshold region and the toponium state discussed in chapter~1.

\underline{The full Run~II data: high $\tb$}. 

\begin{figure}[!h]
\centering
\vspace*{-2mm}
\includegraphics[height=0.49\textwidth]{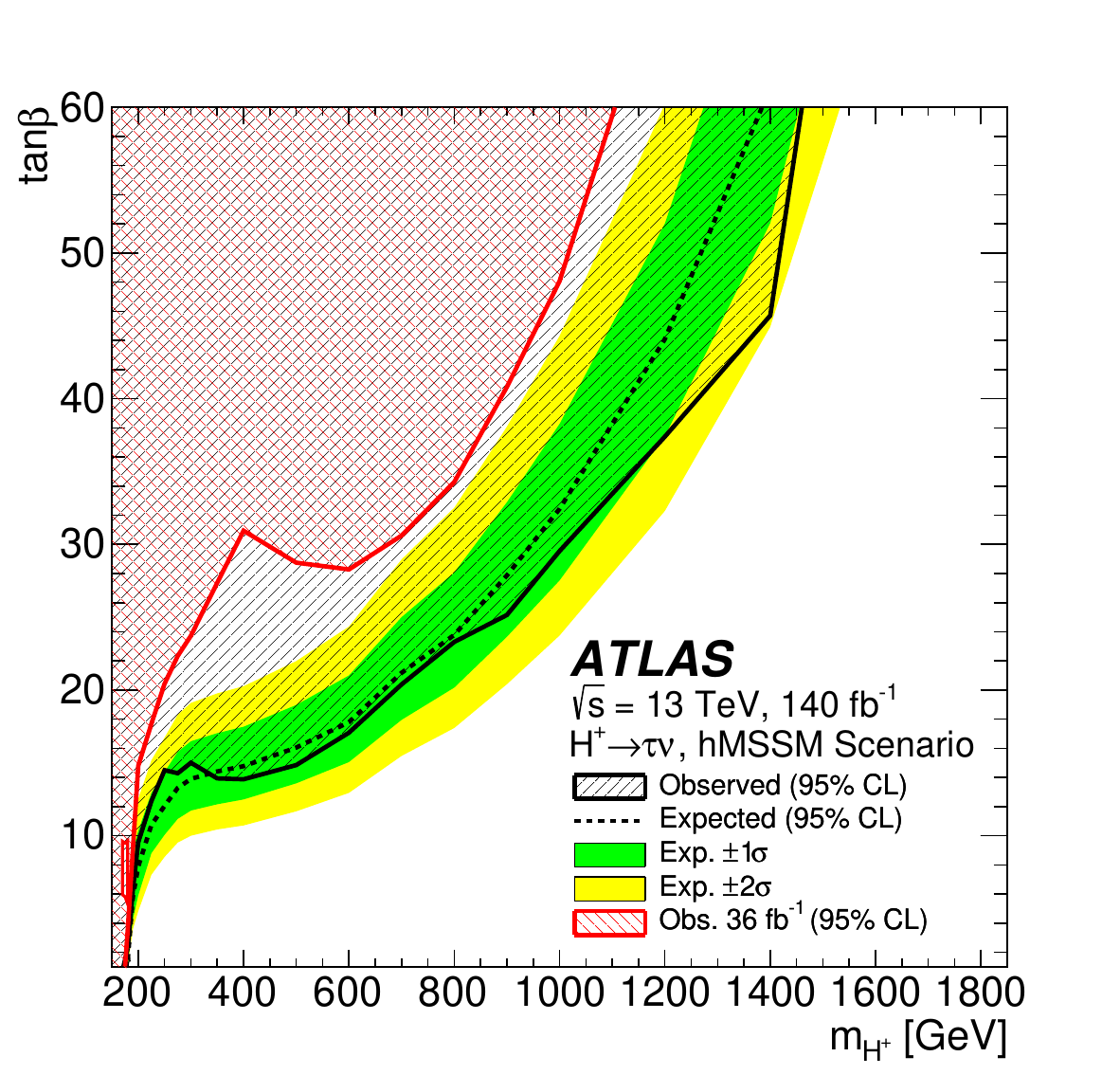}\hspace*{0.025\textwidth}\includegraphics[height=0.46\textwidth]{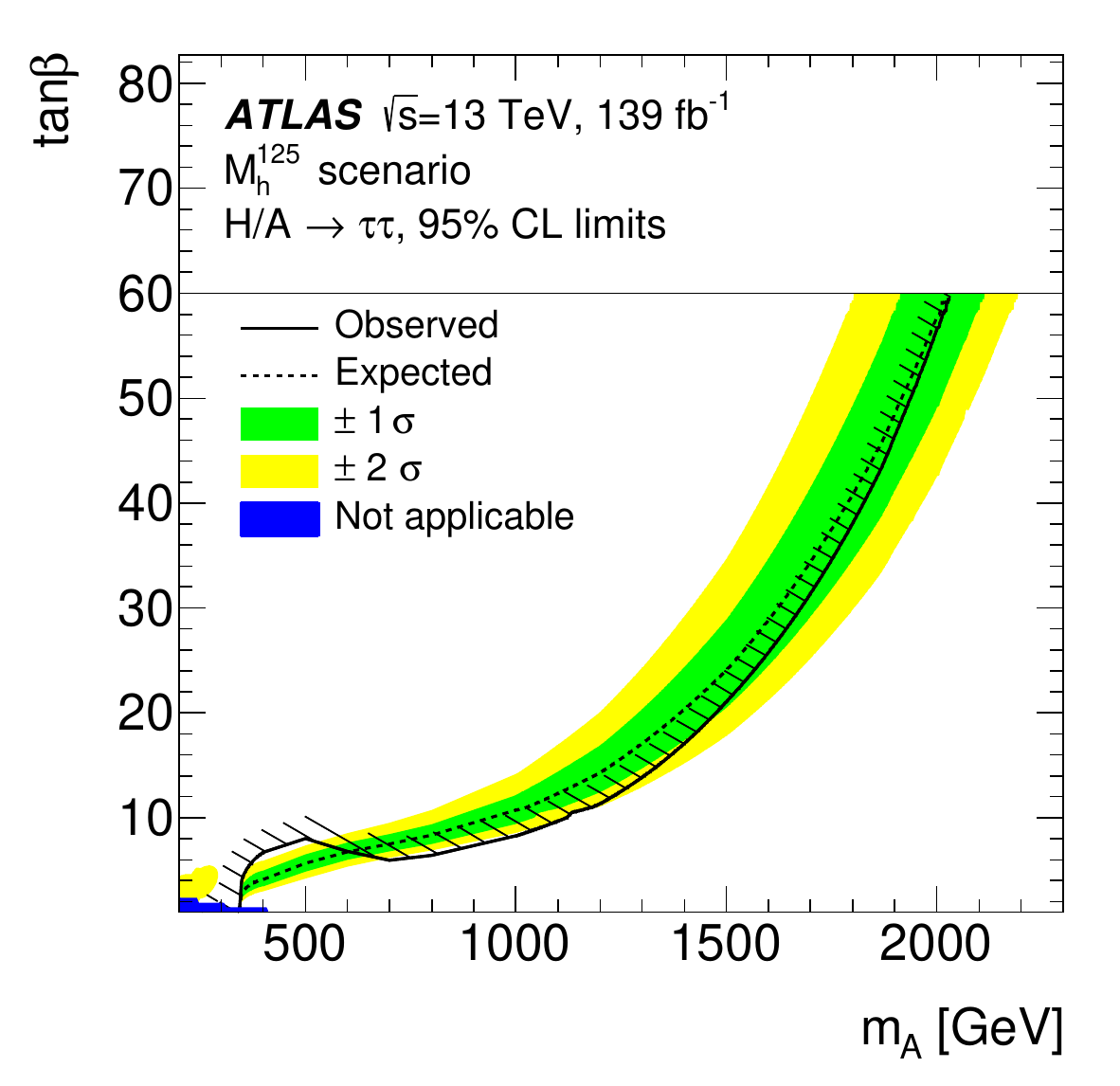}
\vspace*{-1mm}
\caption{Left: regions of the hMSSM $[M_{H^\pm},\tb]$ plane excluded at 95\%CL by the ATLAS search for $H^\pm\to\tau\nu$ with 140 fb$^{-1}$, compared with the result with 36 fb$^{-1}$ (red hatched)~\cite{ATLAS:2025Htaunu}. Right: observed and expected 95\%CL limits on $\tb$ as a function of $M_A$ in the $M_h^{125}$ scenario from the ATLAS search for $H/A\to\tau\tau$ with 139 fb$^{-1}$~\cite{tau-ATLAS}.}
\label{fig:MSSM-highTB-2}
\vspace*{-5mm}
\end{figure}

With the full 140 fb$^{-1}$ Run~II data, the constraints at high $\tb$ have been improved, but only slightly, as illustrated with two ATLAS examples in Fig.~\ref{fig:MSSM-highTB-2}. The search for $H^\pm\to\tau\nu$~\cite{ATLAS:2025Htaunu}, shown in the left panel together with the previous result with 36 fb$^{-1}$, now excludes $\tb\gsim10$--15 for $M_{H^\pm}=200$--400 GeV and extends the reach at $\tb=60$ from about 1.1 TeV to about 1.45 TeV. The search for $H/A\to\tau\tau$~\cite{tau-ATLAS}, shown in the right panel in the $M_h^{125}$ scenario, which is very close to the hMSSM, excludes $\tb\!\gsim8\!$ for $M_A\!\approx\!400$--800 GeV and $\tb\!\gsim\!10$ for 1 TeV, the excluded region reaching $M_A\! \approx2 \! $ TeV for $\tb\!=\!60$, compared to $\approx\! 1.6\,$TeV with the 2016 data. The gain, a factor of about two in $\tb$ at fixed mass and 20--30\% in mass reach at large $\tb$, is modest despite the fourfold increase in luminosity, as expected for searches of heavy states with steeply falling cross sections, the sensitivity scaling only like the square root of the luminosity in the background--dominated regime; a substantial improvement at high $\tb$ will require the HL--LHC.

\underline{The CMS summary at low $\tb$}. 

\begin{figure}[!h]
\centering
\vspace*{-2mm}
\begin{minipage}[c]{0.85\textwidth}\centering\includegraphics[width=\textwidth]{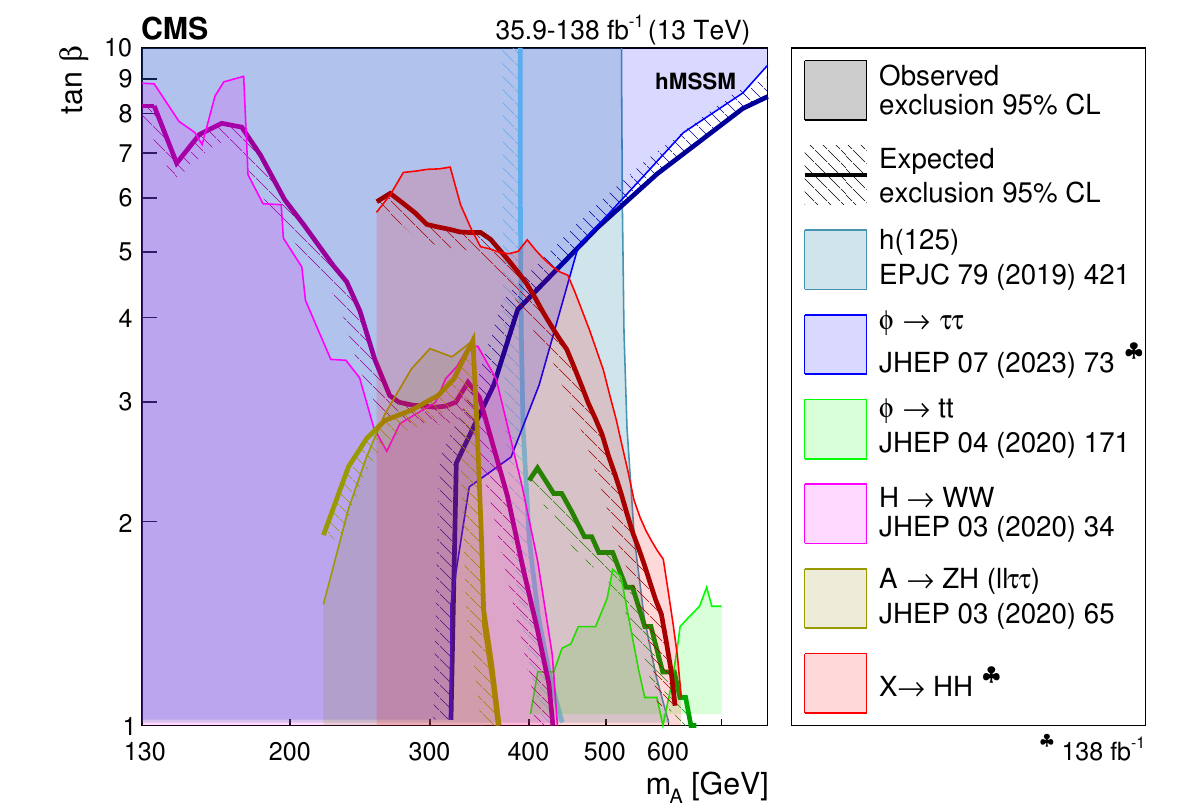}\end{minipage}
\vspace*{-2mm}
\caption{Summary of the CMS exclusions in the low $\tb\le10$ region of the hMSSM from the measurements of the $h(125)$ couplings and from the $\tau\tau$, $t\bar t$, $\mu\mu$, $WW$, $A\to Zh$ and $hh$ searches with 36--138 fb$^{-1}$~\cite{CMS:2024phk}.}
\label{fig:MSSM-CMS-summary}
\vspace*{-2mm}
\end{figure}

Before turning to the low $\tb$ region with the full Run~II data, it is useful to show the summary of the CMS constraints on this MSSM region, $\tb\le10$, given in Fig.~\ref{fig:MSSM-CMS-summary}.

The search combines the exclusions from the measured couplings of the observed Higgs boson, which cover the entire region below $M_A\approx400$ GeV, with those from the direct searches in the $\tau\tau$, $t\bar t$, $\mu\mu$, $WW$, $A\to Zh$ and $hh$ channels, most of them with the 2016 data and some with the full Run~II data (36--138 fb$^{-1}$), the $t\bar t$ channel extending the exclusion to $M_A\approx700$ GeV at the lowest $\tb$ values~\cite{CMS:2024phk}.

\underline{The full Run~II data: low $\tb$}. 

\begin{figure}[!h]
\centering
\hspace*{-2mm}
\includegraphics[height=0.41\textwidth]{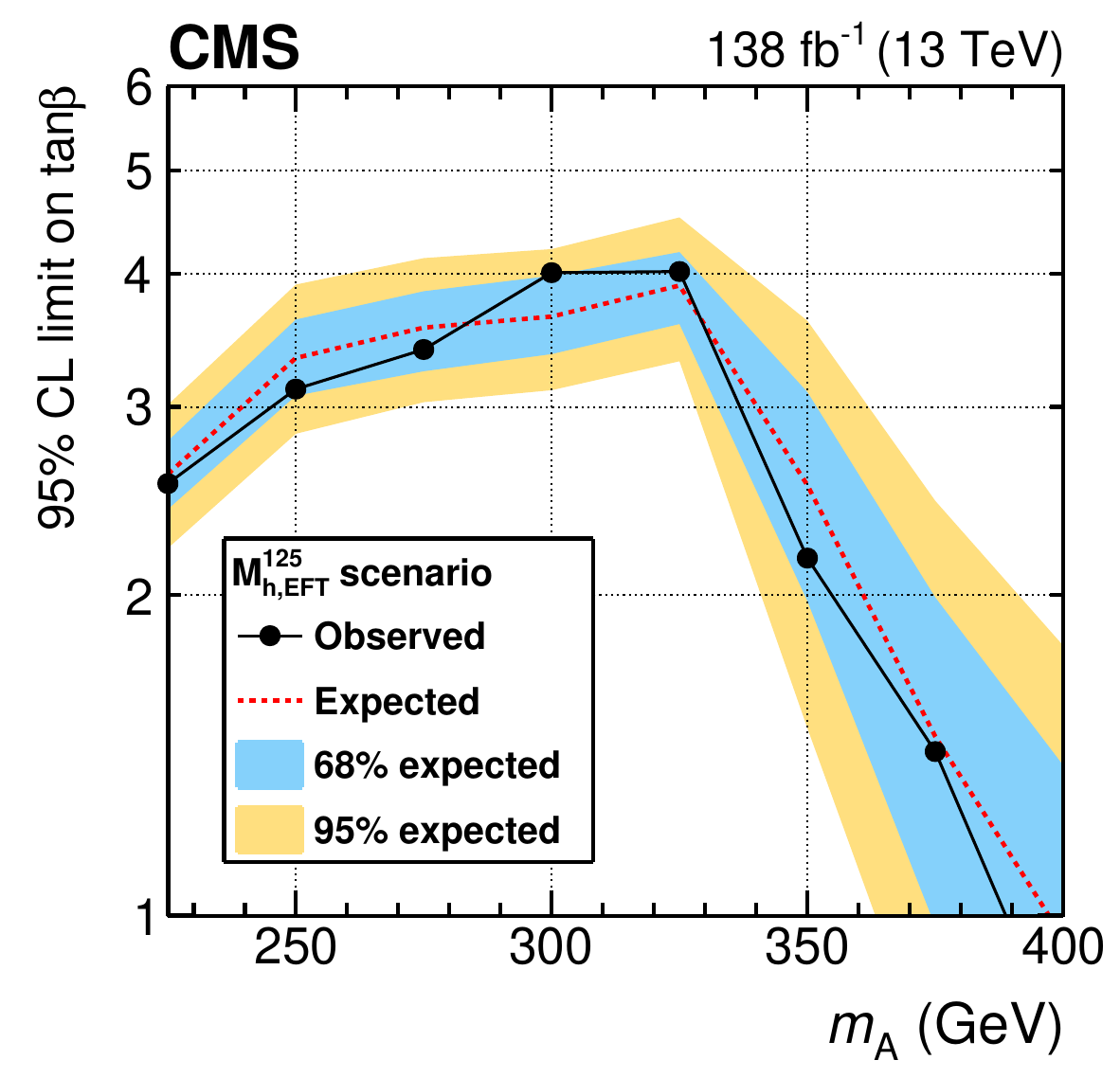}\hspace*{-2mm}\includegraphics[height=0.41\textwidth]{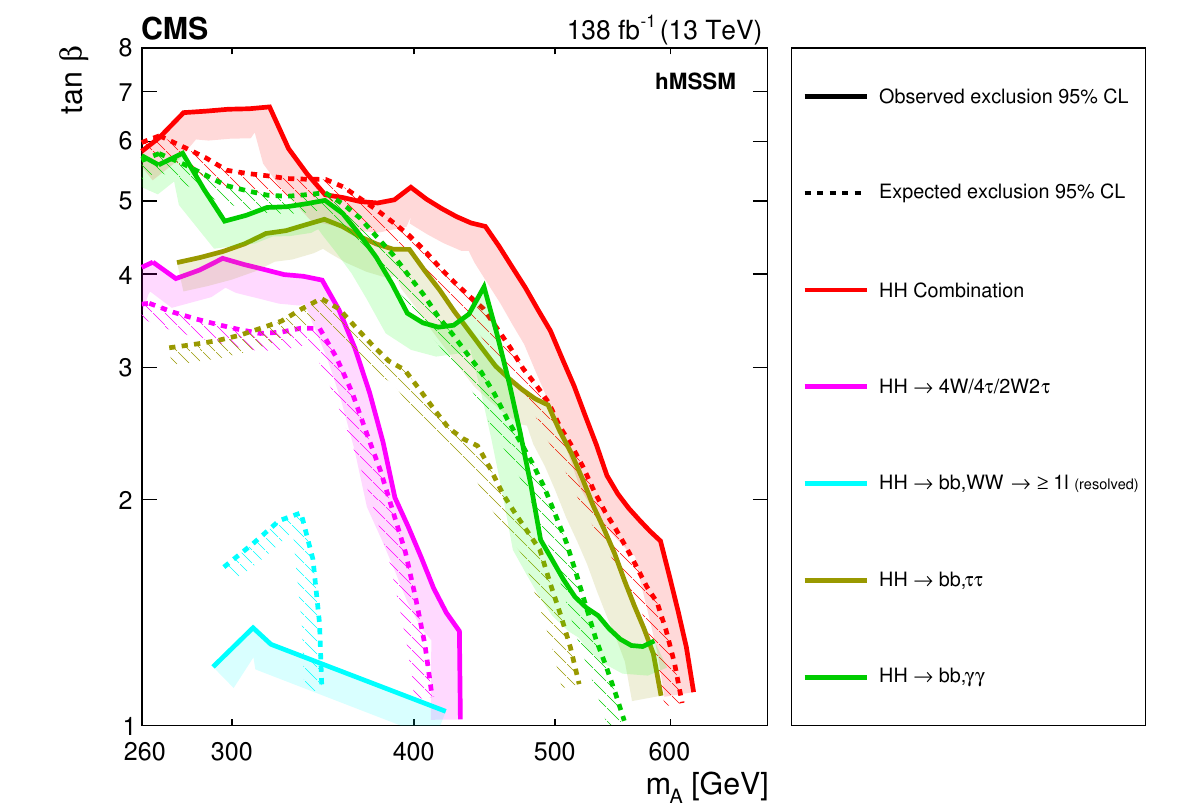}
\caption{Left: lower 95\%CL limit on $\tb$ as a function of $M_A$ in the $M_h^{125}$(EFT) scenario from the CMS search for $A\to Zh\to\ell\ell\tau\tau$ with the full Run~II data~\cite{CMS:2025bvl}. Right: exclusion contours in the hMSSM $[M_A,\tb]$ plane of the CMS searches for $H\to hh$ in the individual channels and their combination~\cite{CMS:2024phk}.}
\label{fig:MSSM-lowTB-2}
\end{figure}

More importantly, the low $\tb$ region, which was only partly covered with the early data, has been probed much more seriously with the full Run~II data, as illustrated by two CMS searches in Fig.~\ref{fig:MSSM-lowTB-2}. The search for $A\to Zh$ in the $\ell\ell\tau\tau$ final state~\cite{CMS:2025bvl}, which supersedes the earlier searches in the $\ell\ell\tau\tau$ and $\ell\ell b\bar b$ final states~\cite{CMS:2019kca}, excludes in the $M_h^{125}$(EFT) scenario, which is very similar to the hMSSM, the region $\tb\lsim2.5$--4 for $M_A$ between 225 and 340 GeV, the limit falling to $\tb\approx1$ at 400 GeV (left panel); this channel, although suppressed as $c_{\beta-\alpha}^2$ in the decoupling limit, is very efficient below the $t\bar t$ threshold. 

In the same mass range, the CP--even $H$ boson decays with a large branching ratio into pairs of the observed Higgs boson, $H\to hh$, a channel that is also not suppressed at low $\tb$. The resonant $hh$ production has been studied by CMS in many final states, $b\bar bb\bar b$, $b\bar b\tau\tau$, $b\bar b\gamma\gamma$, $b\bar bWW$ and multilepton channels, with up to 139 fb$^{-1}$ of data~\cite{CMS:2024phk}; their combination excludes $\tb\lsim5$--6 for $M_A$ between about 250 and 500 GeV, the excluded region closing near 600 GeV (right panel).

\begin{figure}[!h]
\centering
\includegraphics[height=0.34\textwidth]{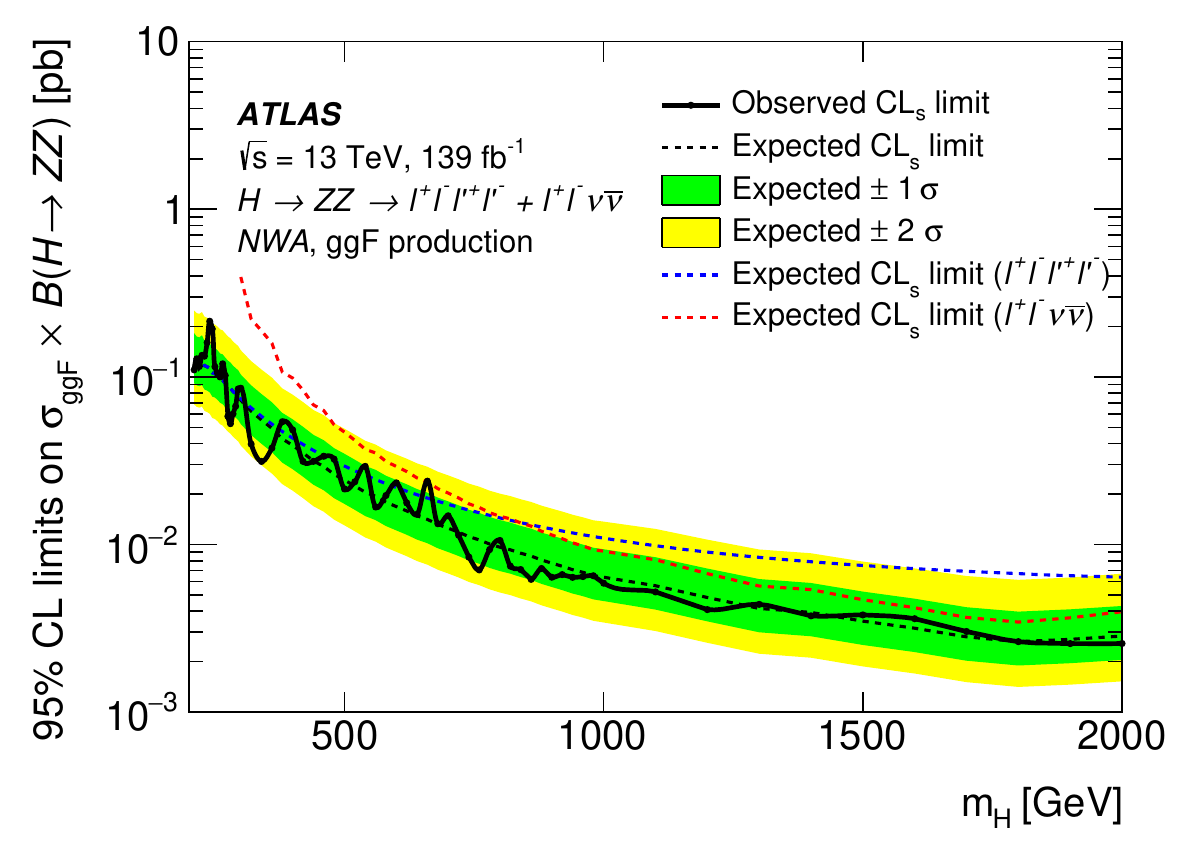}\hspace*{0.1cm}\includegraphics[height=0.34\textwidth]{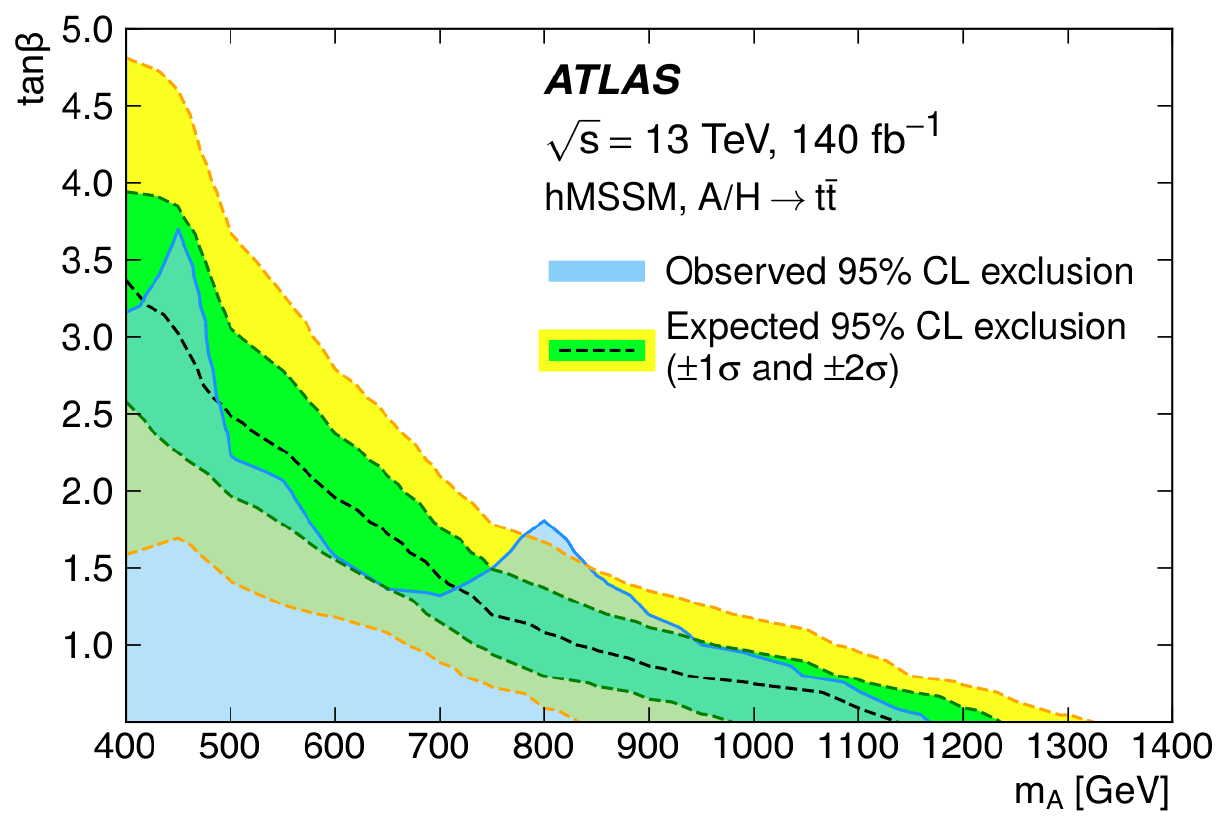}
\vspace*{-.1mm}
\caption{Left: observed and expected 95\%CL upper limits on $\sigma(gg\to H)\times{\rm BR}(H\to ZZ)$ for a narrow heavy scalar as a function of its mass from the ATLAS search with 139 fb$^{-1}$~\cite{ATLAS:2021HZZ}. Right: region of the hMSSM $[M_A,\tb]$ plane excluded at 95\%CL by the ATLAS search for $A/H\to t\bar t$ with 140 fb$^{-1}$~\cite{ATLAS:2024vxm}.}
\label{fig:MSSM-lowTB-3}
\vspace*{-1mm}
\end{figure}

ATLAS has also performed several searches relevant to the low $\tb$ region with the full Run~II data, two examples of which are shown in Fig.~\ref{fig:MSSM-lowTB-3}. The search for a heavy scalar decaying into $ZZ$ in the $4\ell$ and $2\ell2\nu$ final states~\cite{ATLAS:2021HZZ} sets upper limits on $\sigma(gg\to H)\times{\rm BR}(H\to ZZ)$ ranging from about 0.2 pb at $M_H=200$ GeV to a few fb at 2 TeV (left panel), which translate into constraints at low $\tb$ below the $t\bar t$ threshold, where ${\rm BR}(H\to ZZ)$ is not negligible. 

Above the threshold, the search for $A/H\to t\bar t$ with 140 fb$^{-1}$, including the interference with the QCD background~\cite{ATLAS:2024vxm}, excludes in the hMSSM the region $\tb\lsim3.5$ for $M_A\approx400$--450 GeV, $\tb\lsim2$ at 600 GeV and $\tb\lsim1.5$ at 800 GeV, the excluded region extending up to $M_A\approx1.1$ TeV for $\tb\approx1$ (right panel); this is a considerable improvement compared to the early CMS result shown in the right panel of Fig.~\ref{fig:MSSM-lowTB-1}.

\underline{The ATLAS comprehensive summary}. 

\begin{figure}[!h]
\centerline{\hspace*{-1cm}
\includegraphics[width=1.07\textwidth]{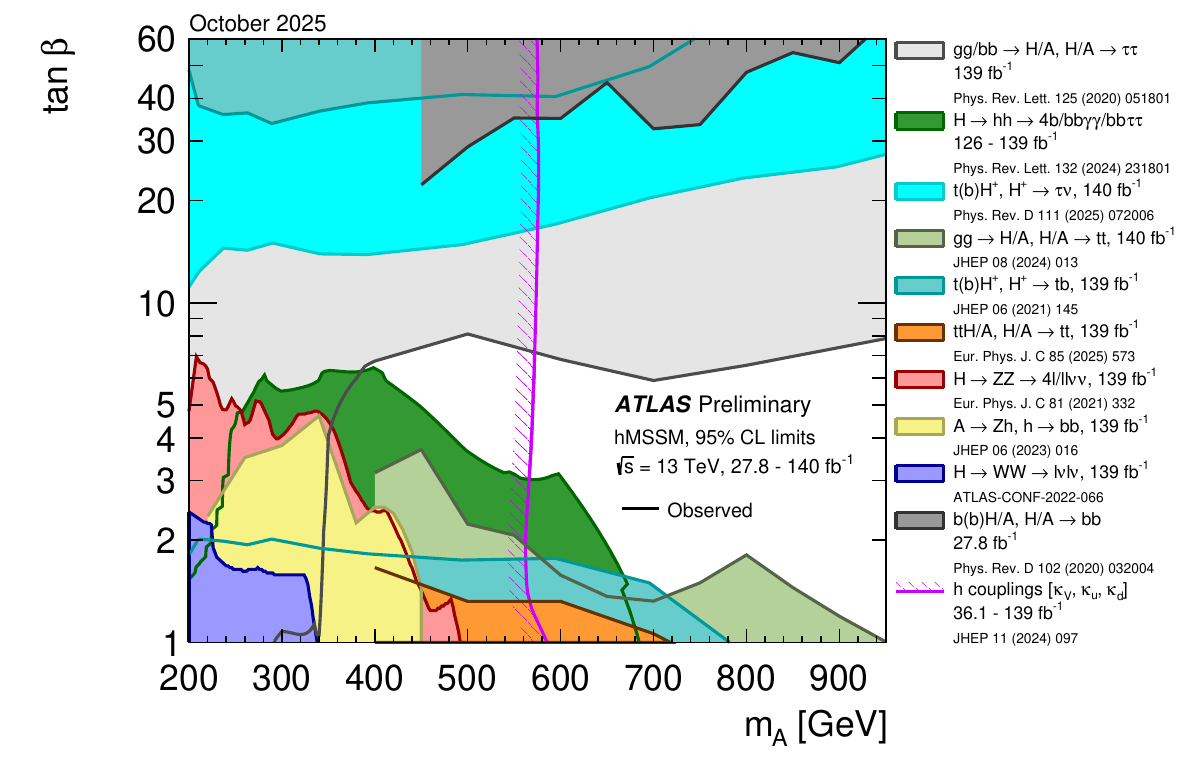}}
\caption{Regions of the $[M_A,\tb]$ plane excluded at 95\%CL in the hMSSM by the ATLAS direct searches for heavy Higgs bosons in the channels indicated on the right--hand side (with the energy, luminosity and reference) and by the fit of the measured rates of the observed Higgs boson, with up to 140 fb$^{-1}$ of data at $\sqrt s=13$ TeV~\cite{ATL-PHYS-PUB-2025-042}.}
\label{ATLAS-all-hMSSM}
\end{figure}

ATLAS has combined, in a single figure, its constraints on the hMSSM from the direct searches for the heavy Higgs bosons and from the fit of the measured production and decay rates of the observed Higgs boson, for $M_A$ between 200 and 950 GeV~\cite{ATL-PHYS-PUB-2025-042}. The result is shown in Fig.~\ref{ATLAS-all-hMSSM}, where the regions excluded at 95\%CL by the various channels are superimposed. All analyses use the 13 TeV data with up to 140 fb$^{-1}$, except the $b\bar b$ channel, and the cross sections and branching ratios follow the recommendations of the LHCHWG~\cite{YR4}. The channels are the following:

-- The fit of the  observed Higgs couplings, parameterized by $\kappa_V$, $\kappa_u$ and $\kappa_d$~\cite{ATLAS:2024kappa}, excludes $M_A\lsim570$ GeV for all $\tb$ values: this indirect constraint, which results from the departure from the decoupling limit at low $M_A$, is now the most powerful one at low masses;

-- At high $\tb$, the $gg/b\bar b\to H/A\to\tau^+\tau^-$ search~\cite{tau-ATLAS} excludes $\tb\gsim6$--8 for $M_A\approx350$--500 GeV and $\tb\gsim18$--20 at $M_A\approx950$ GeV; it is complemented by the $t(b)H^\pm\to t(b)\tau\nu$ search~\cite{ATLAS:2025Htaunu}, which excludes the region $\tb\gsim20$--40, and by the $b(b)H/A\to b(b)b\bar b$ search with 27.8 fb$^{-1}$~\cite{ATLAS:2020bbH}, which excludes $\tb\gsim25$--40 for $M_A$ between 450 and 950 GeV;

-- At low $\tb$ and below the $t\bar t$ threshold, the channels $H\to WW\to\ell\nu\ell\nu$~\cite{ATLAS:2022HWW}, $H\to ZZ\to4\ell,2\ell2\nu$~\cite{ATLAS:2021HZZ} and $A\to Zh\to Zb\bar b$~\cite{ATLAS:2023AZh} exclude the region $\tb\lsim2$--5 for $M_A\approx200$--400 GeV, while $H\to hh\to b\bar bb\bar b,b\bar b\gamma\gamma,b\bar b\tau\tau$~\cite{ATLAS:2024hhres} excludes $\tb\lsim5$--6 for $M_A$ between about 300 and 700 GeV;

-- At low $\tb$ and above the $t\bar t$ threshold, the $gg\to H/A\to t\bar t$ search including the interference with the QCD background~\cite{ATLAS:2024vxm} excludes $\tb\lsim3$ around $M_A\approx500$ GeV and $\tb\lsim1.5$--2 up to $M_A\approx950$ GeV, the four--top search $t\bar tH/A\to t\bar tt\bar t$~\cite{ATLAS:2025tttt} excludes $\tb\lsim1.3$--1.5 for $M_A\approx450$--800 GeV, and the $t(b)H^\pm\to t(b)tb$ search~\cite{ATLAS:2021Htb} excludes $\tb\lsim2$ up to $M_A\approx700$ GeV.

\noindent\underline{Summary of the MSSM Higgs searches}. 

Combining the ATLAS and CMS results, the situation in the hMSSM, which is a good approximation of the MSSM with heavy superparticles, can be summarized as follows. The low mass region, $M_A\lsim570$ GeV, is excluded for all $\tb$ values, mainly by the measurements of the couplings of the observed Higgs boson, and also by the direct searches in most of this region: $\tau\tau$ (and $H^\pm\to\tau\nu$, $b\bar b$, $\mu\mu$) at high $\tb$, and $WW$, $ZZ$, $Zh$, $hh$ and $t\bar t$ at low $\tb$. Above this value, the high $\tb$ region is excluded by the $\tau\tau$ searches, which are the best probes there, up to masses of 1.5--2.1 TeV for $\tb\gsim40$--60, and the low $\tb$ region, $\tb\lsim1.5$--3, by the $t\bar t$, four--top and $H^\pm\to tb$ searches, which are the best probes for $M_A$ above the $t\bar t$ threshold, the $hh$ channel being the most powerful one below. 

What remains is a wedge of intermediate $\tb$ values, opening above $M_A\approx570$ GeV between $\tb\approx2$--3 and $\tb\approx7$--8 and widening at higher masses, reaching $\tb\approx2$--8 for $M_A\approx1$ TeV, in which the couplings of the heavy Higgs bosons to both top and bottom quarks are too small for the present searches. This wedge, together with the region of masses above 1 TeV, will be probed by the HL--LHC through the $\tau\tau$, $t\bar t$ and $tb$ channels, as discussed in chapter~4, the interference effects discussed in \S\ref{sec:SUSY-interference} being then important for the interpretation of the $t\bar t$, $b\bar bb\bar b$ and $tbtb$ searches.

\underline{A first result with Run~III data}. 

\begin{figure}[!h]
\centering
\begin{minipage}[c]{0.47\textwidth}\centering
\includegraphics[width=\textwidth,trim=5 0 8 0,clip]{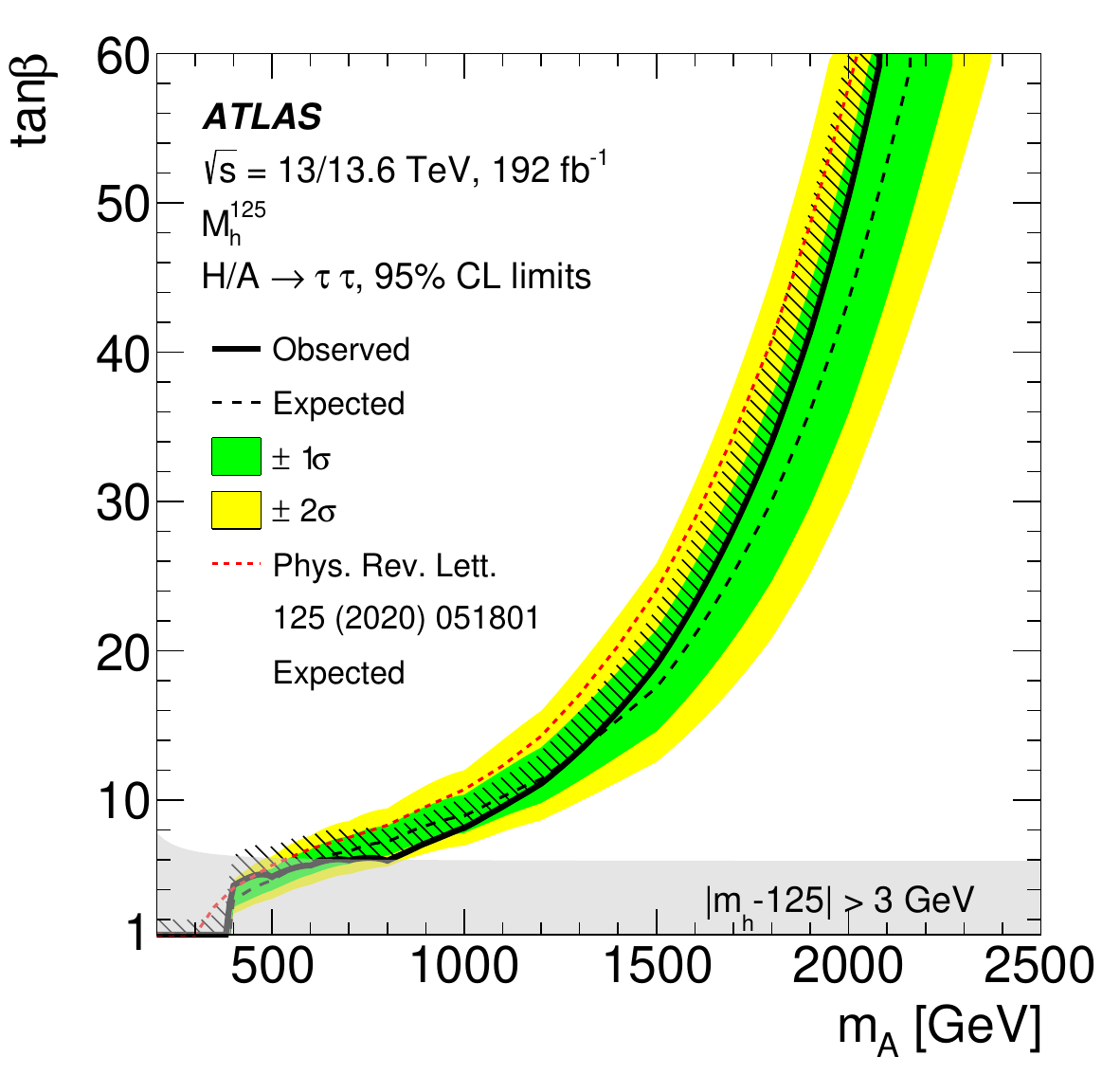}
\end{minipage}\hfill
\begin{minipage}[c]{0.515\textwidth}\centering
\includegraphics[width=0.495\textwidth]{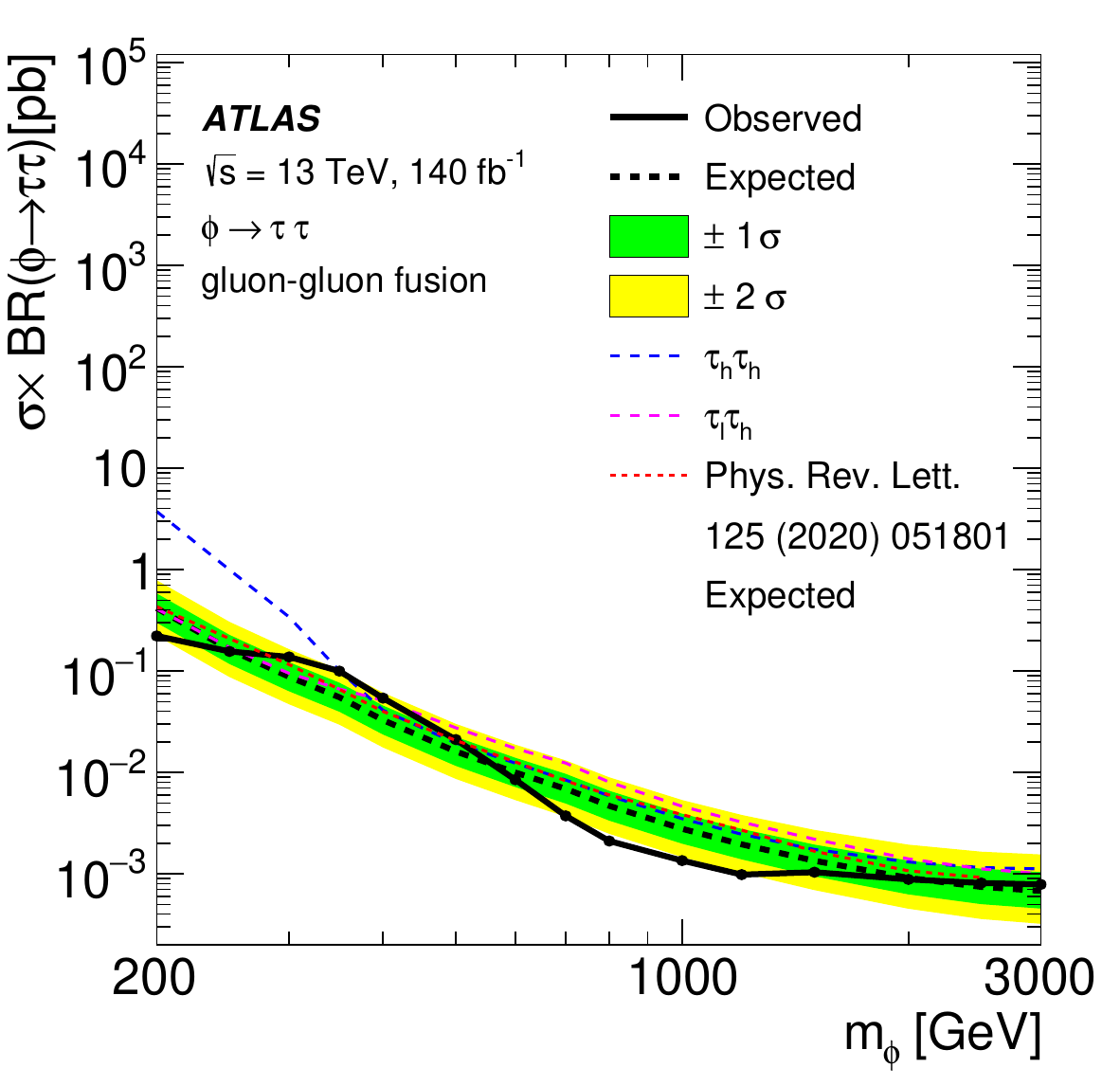}\hfill\includegraphics[width=0.495\textwidth]{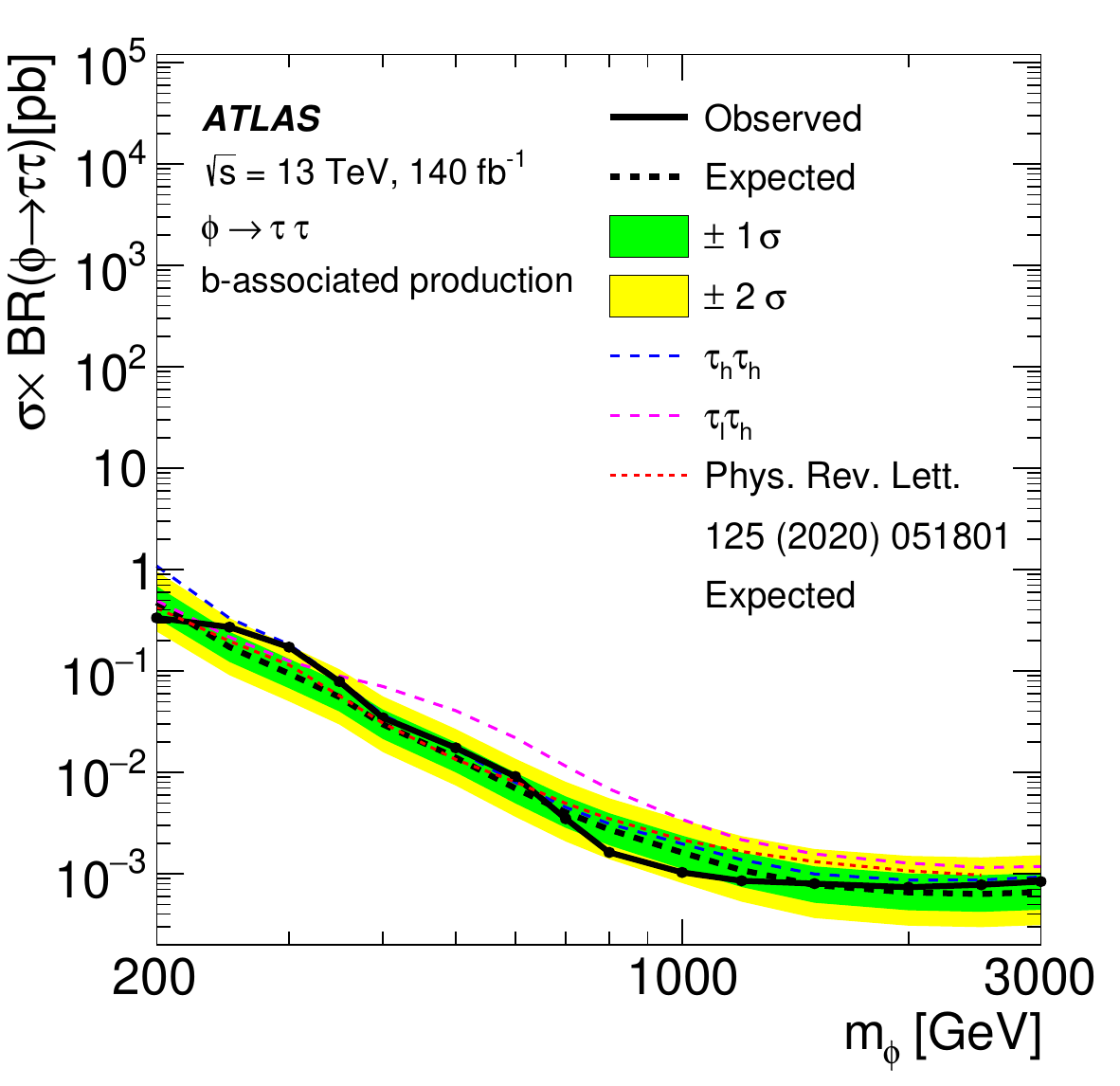}\\[1mm]
\includegraphics[width=0.495\textwidth]{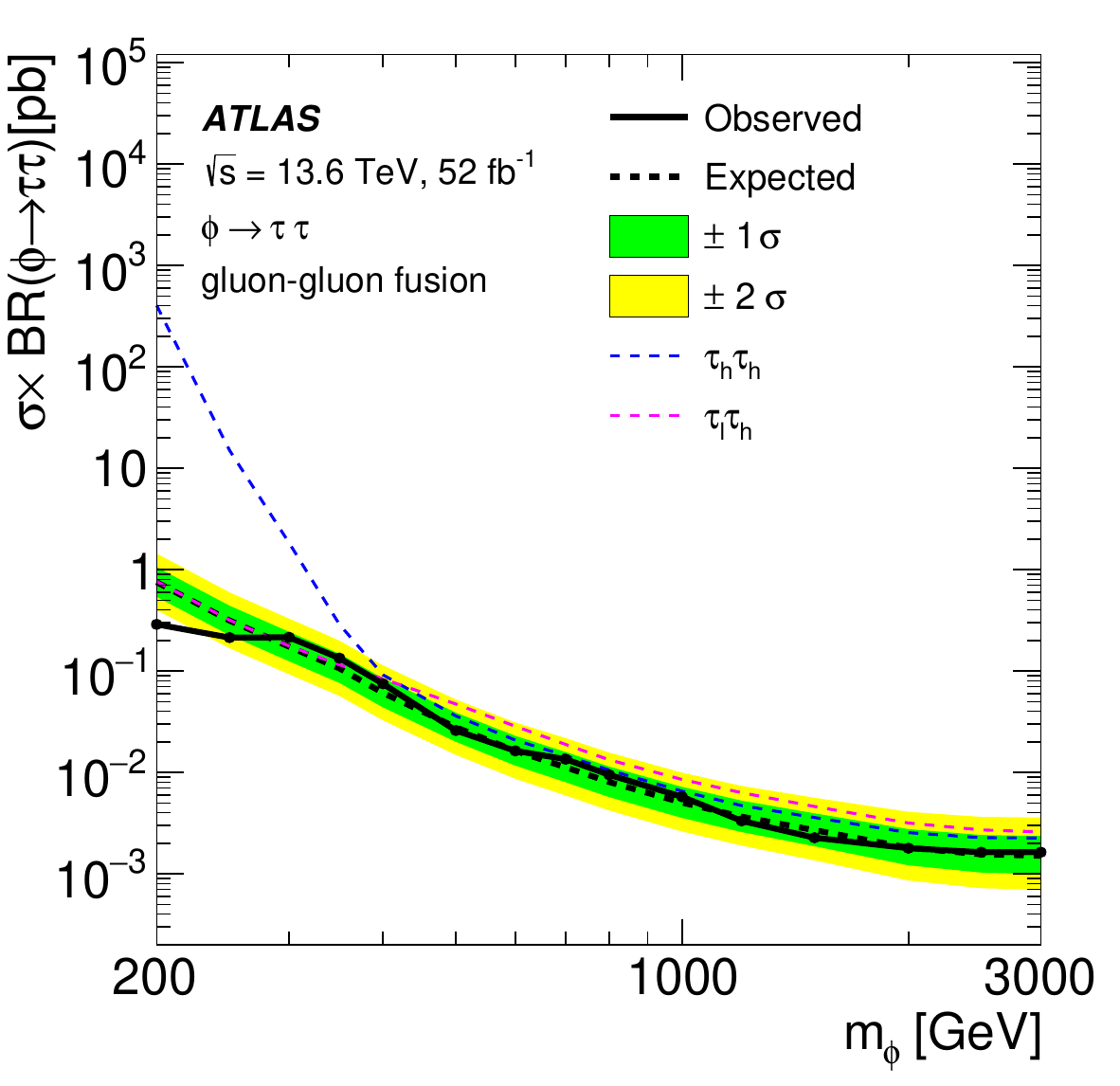}\hfill\includegraphics[width=0.495\textwidth]{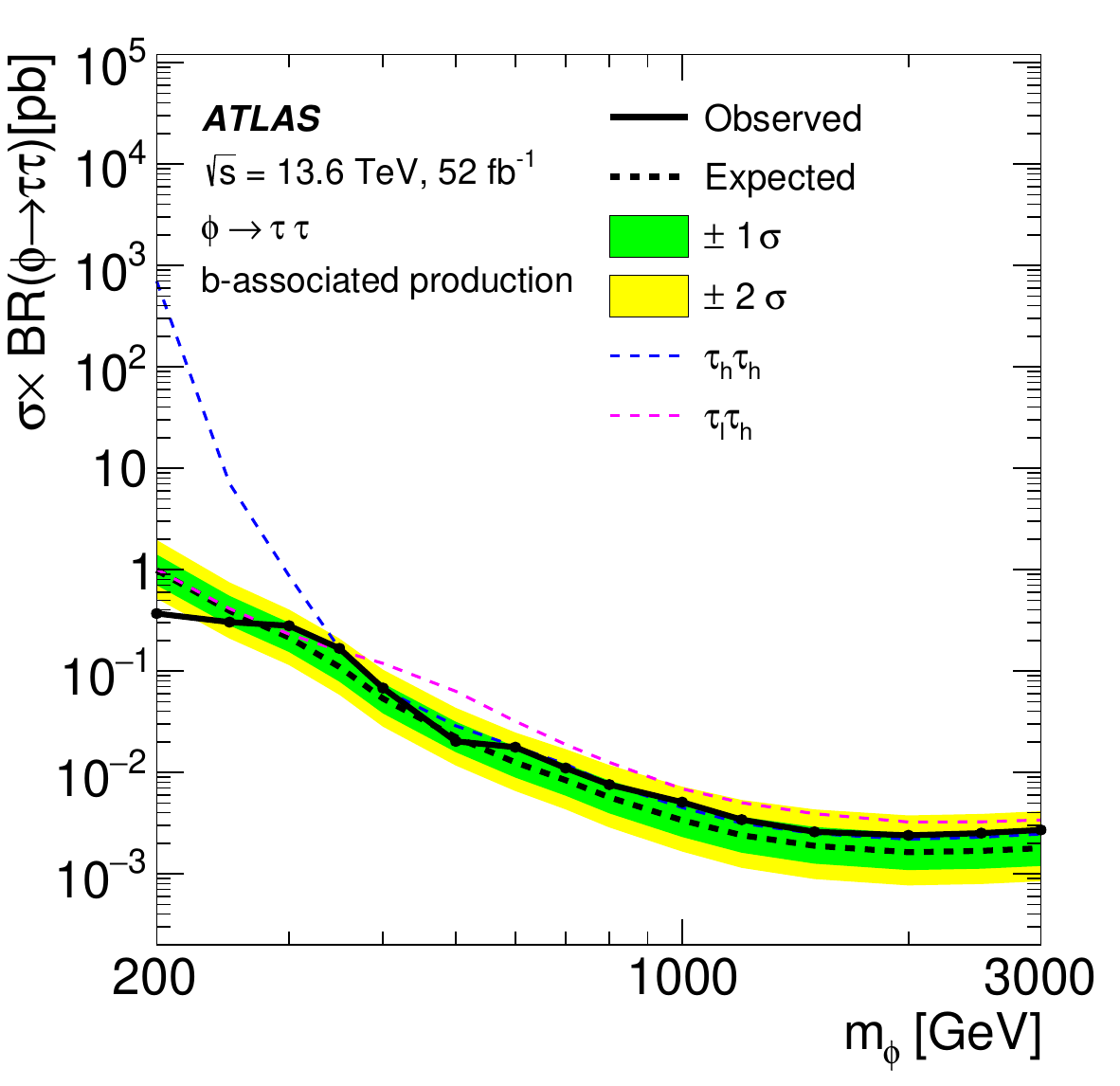}
\end{minipage}
\caption{The first ATLAS search for $H/A\to\tau\tau$ with Run~III data, using 140 fb$^{-1}$ at 13 TeV and 52 fb$^{-1}$ at 13.6 TeV~\cite{ATLAS:2026tautau}. Left: observed and expected 95\%CL exclusion in the $[M_A,\tb]$ plane of the $M_h^{125}$ scenario; the dotted red line is the expected limit of the previous analysis with the Run~II data. Right: 95\%CL limits on $\sigma\times{\rm BR}(\Phi\to\tau\tau)$ for gluon fusion (left) and $b\bar b\Phi$ production (right) with the 13 TeV (top) and 13.6 TeV (bottom) data; at 13 TeV, the expected limits of the previous analysis are also shown (dotted red).}
\label{fig:MSSM-RunIII-ATLAS}
\end{figure}

ATLAS has just released the first search for $H/A\to\tau\tau$ that includes Run~III data~\cite{ATLAS:2026tautau}: the full Run~II sample of 140 fb$^{-1}$ at 13 TeV, reanalyzed with improved $\tau$ reconstruction and identification, is combined with 52 fb$^{-1}$ collected at 13.6 TeV. The limits on $\sigma\times{\rm BR}(\Phi\to\tau\tau)$ for gluon fusion and $b\bar b\Phi$ production, shown in the right panel of Fig.~\ref{fig:MSSM-RunIII-ATLAS}, are the first ones obtained at 13.6 TeV; with the smaller data sample, they vary from 0.3 (0.4) pb at $M_\Phi=200$ GeV to 2 (3) fb at 3 TeV for gluon fusion ($b\bar b\Phi$ production), compared to 0.2 (0.3) pb and 0.8 (0.9) fb with the 13 TeV data. On the same Run~II data, the new analysis is about 20\% more sensitive than the previous one. 

In the $M_h^{125}$ scenario which, at high $\tan\beta$, is similar to the hMSSM, the combination excludes $\tb>8$ at $M_A=1$ TeV, $\tb>19$ at 1.5 TeV and $\tb>50$ at 2 TeV, the excluded region reaching $M_A\approx2.1$ TeV for $\tb=60$ (left panel of Fig.~\ref{fig:MSSM-RunIII-ATLAS}); the expected limit improves from $\tb>11$ to $\tb>9$ at 1 TeV and from $\tb>58$ to $\tb>43$ at 2 TeV. With only about one third of the Run~III data, this is already close to the reach expected with the full Run~II+III data, $\tb\approx8$ at $M_A=1$ TeV, discussed below: the improvements of the analysis techniques count as much as the additional luminosity, and the full Run~III data should go beyond these projections.

\underline{The expectation after Run III}

Before the HL--LHC, several developments will make these limits more stringent. First, the full Run~III data, which will roughly double the integrated luminosity with a slightly higher c.m.\ energy of 13.6 TeV, will improve the limits on the production cross sections by a factor of about 1.5 in the background--dominated channels, extending the excluded mass ranges by 100--200 GeV at high masses. Second, a proper treatment of the interference between the signal and the QCD background in the $gg\to H/A\to t\bar t$ channel, which produces peak--dip structures rather than simple resonances, is essential in the low $\tb$ region; it has started to be included in the experimental analyses~\cite{ATLAS:2024vxm,CMS:2019pzc}, and its combination with an accurate description of the $t\bar t$ threshold region, where the toponium bound state has now been observed~\cite{CMS:2025toponium}, will allow the sensitivity of this channel to be fully exploited. Third, new channels and production modes can contribute, such as the production of the heavy Higgs bosons in association with top or bottom quarks, $pp\to t\bar tH/A\to t\bar tt\bar t$~\cite{ATLAS:2025tttt} and $b\bar bH/A\to b\bar bb\bar b$, or the charged Higgs boson in $tbH^\pm\to tbtb$, which probe the intermediate $\tb$ ``wedge'' (the interference also matters there, at the 10\% level; see \S\ref{sec:SUSY-interference}). 

\begin{figure}[H]
\centering
\includegraphics[width=0.5\textwidth]{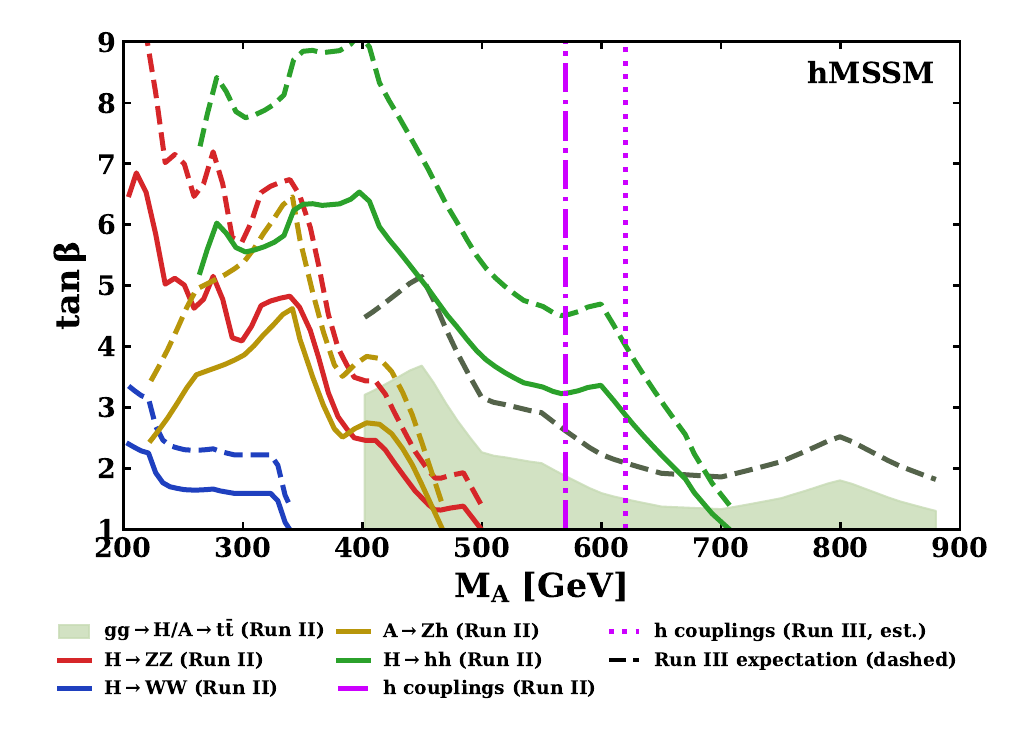}\hspace*{-3mm}
\includegraphics[width=0.5\textwidth]{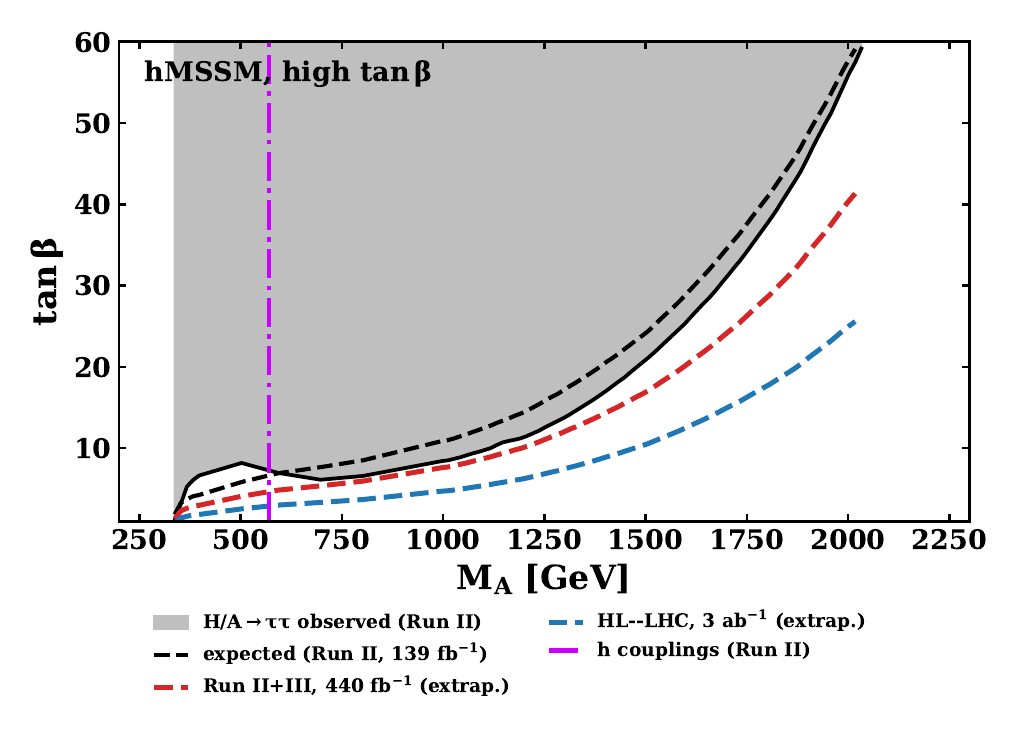}
\vspace*{-2mm}
\caption{Expected sensitivities in the hMSSM. Left: low $\tb$ region, with the present (Run~II) exclusions in the $H\to ZZ,WW$, $A\to Zh$, $H\to hh$ and $t\bar t$ channels including the interference effects (solid lines, shaded area) and their extrapolation to the full Run~II+III data, about 440 fb$^{-1}$ (dashed). Right: high $\tb$ region, with the ATLAS $H/A\to\tau\tau$ observed exclusion and expected limit with 139 fb$^{-1}$~\cite{tau-ATLAS} and their extrapolation to Run~II+III and to the HL--LHC. The extrapolations assume that the limits scale like the square root of the luminosity and the rates like $\cot^2\beta$ (left) or $\tan^2\beta$ (right); vertical lines: $h$ coupling constraints (Run~III: rough estimate).}
\label{fig:hMSSM-RunIII}
\vspace*{-3mm}
\end{figure}

Finally, the combination of the ATLAS and CMS results and of the various channels, improved identification of $b$ jets, $\tau$ leptons and boosted objects with machine--learning techniques, and more precise theoretical predictions for the production cross sections will further increase the sensitivity. The expected impact of the full Run~III data and of the interference effects at low $\tb$, and of the full Run~III and HL--LHC data in the $\tau\tau$ channel at high $\tb$, is illustrated in Fig.~\ref{fig:hMSSM-RunIII}: at high $\tb$, the expected reach increases from $\tb\approx 11$ to 8 (5) at $M_A=1$ TeV and from 24 to 17 (10) at $M_A=1.5$ TeV with Run~II+III (HL--LHC) data.

These conclusions hold in the hMSSM, i.e.\ with all superparticles heavy. If some of them are light, the picture is modified: the decays of the heavy Higgs bosons into charginos, neutralinos or sfermions reduce the branching ratios of the searched channels and weaken the limits, while the loops of light stops or charginos affect the couplings of the $h$ boson. In the NMSSM, the additional singlet states and the possibility of alignment without decoupling allow lighter heavy Higgs bosons to remain viable, as we discuss now.

\clearpage

\subsection{Non minimal supersymmetric extensions of the SM} 

The Higgs sector in supersymmetric theories may be more complicated if some
basic assumptions of the MSSM discussed earlier, like the absence of new sources of
CP  violation, the presence of only two Higgs doublet fields, or the
conservation of $R$--parity, are relaxed. For instance, if CP--violation is
present in the SUSY sector, an element that is in principle required if the
model has also to explain baryogenesis at the weak scale, the new phases will
enter the MSSM Higgs sector through  the large radiative corrections and alter
the Higgs masses and couplings. In particular, the three neutral Higgs states
will not have definite CP quantum numbers and will mix with each other to
produce the physical states \cite{Lee:2003nta,Accomando:2006ga}.

Another interesting extension is the next--to--minimal supersymmetric SM,
the NMSSM \cite{Ellwanger:2009dp,Maniatis:2009re,Djouadi:2008uw,Baum:2017enm} 
which has rather interesting features. 
It consists of simply introducing a complex iso-scalar field which naturally
generates a weak scale value for the supersymmetric Higgs--higgsino parameter
$\mu$  \cite{Nilles:1982mp,Frere:1983ag,Kim:1983dt}. Also in this case, the
Higgs sector is extended to contain an extra CP--even and one CP--odd Higgs
particles that could be very light with a
quite interesting phenomenology
\cite{Ellis:1988er,Drees:1988fc,Ellwanger:2004xm}. 

These are the two models beyond the MSSM that we will discuss here\footnote{Many other SUSY extensions have been discussed, like those with an extended gauge sector, which naturally increase the tree--level $M_h$ so as to lower the SUSY scale and avoid fine--tuning; see Refs.~\cite{Batra:2003nj,Maloney:2004rc}.}, and very briefly.

\subsubsection{The CP--violating MSSM}
\label{sec:CPVMSSM}

~~~~\underline{The sources of CP violation and their impact on the Higgs sector}. 

In the discussion of the MSSM Higgs sector so far, all the SUSY parameters were assumed to be real. In general, however, several parameters of the Lagrangian can be complex: the higgsino mass parameter $\mu$ of the superpotential and, in the soft SUSY--breaking Lagrangian, the gaugino masses $M_{1,2,3}$, the trilinear couplings $A_f$ and the bilinear Higgs mass parameter $B\mu$. Not all the phases are physical, as some of them can be removed by redefinitions of the fields: in the case of universal phases for the gaugino masses and the trilinear couplings, and after using the freedom to make $B\mu$ real, the physical phases are those of the reparametrization--invariant combinations~\cite{Dugan:1984qf,Pilaftsis:1999qt}
\beq
{\rm arg}\left(\mu A_f\right)\, ,\qquad {\rm arg}\left(\mu M_i\right)\, .
\label{eq:CPV-phases}
\eeq
These phases provide new sources of CP violation, beyond the phase of the CKM matrix, which are needed for electroweak baryogenesis, and they can affect the properties of the sparticles and of the Higgs bosons. They are, however, strongly constrained by the electric dipole moments (EDMs) of the electron and the neutron, as discussed below.

At tree level, the MSSM Higgs potential is CP conserving, as a possible phase of $B\mu$ can be absorbed by a rephasing of the Higgs doublets, and the vevs can be chosen real. CP violation is, however, induced in the Higgs sector by radiative corrections, through the loops of third--generation squarks, whose couplings to the Higgs bosons involve the complex parameters $\mu$ and $A_{t,b}$~\cite{Pilaftsis:1998pe,Pilaftsis:1998dd,Demir:1999hj,Pilaftsis:1999qt,Choi:2000wz,Carena:2000yi}. The neutral Higgs mass matrix in the basis of the CP--even $\phi_{1,2}$ and the CP--odd $A$ fields (the combination $A=-\sin\beta A_1\!+\! \cos\beta A_2$ of the CP--odd components of the two doublets orthogonal to the Goldstone boson) is then a $3\times3$ matrix,
\beq
{\cal M}^2_{H}=\left(\begin{array}{cc}{\cal M}^2_S&{\cal M}^2_{SP}\\({\cal M}^2_{SP})^T&{\cal M}^2_P\end{array}\right),
\label{eq:CPV-matrix}
\eeq
where ${\cal M}^2_S$ is the $2\!\times2\!$ CP--even mass matrix of \S\ref{sec:SUSY-RC}, ${\cal M}^2_P$ the pseudoscalar mass squared and ${\cal M}^2_{SP}$ the scalar--pseudoscalar mixing, which vanishes when CP is conserved. The latter is dominated by stop loops and, for a common soft SUSY--breaking scale $M_S$ and up to terms that depend on $\tb$ and on the sbottom sector, 
is given by~\cite{Pilaftsis:1999qt,Carena:2000yi}
\beq
{\cal M}^2_{SP}\simeq\frac{m_t^4\,|\mu||A_t|}{32\pi^2v^2M_S^2}\,\sin\phi_{\rm CP}\left(\frac{|A_t|^2}{M_S^2}-6\right),\qquad \phi_{\rm CP}={\rm arg}(\mu A_t)\, .
\label{eq:CPV-SP}
\eeq
 The mixing is thus large for large values of $|\mu|$ and $|A_t|$ compared to $M_S$ and for maximal phases, $\phi_{\rm CP}\approx90^\circ$. As the pseudoscalar $A$ is no longer a mass eigenstate, the charged Higgs mass $M_{H^\pm}$ is used as an input instead of $M_A$. The matrix of eq.~(\ref{eq:CPV-matrix}) is diagonalized by a $3\times3$ orthogonal matrix $O$, $(\phi_1,\phi_2,a)^T_\alpha=O_{\alpha i}H_i$, giving three neutral states $H_{1,2,3}$, ordered in mass, which do not have definite CP quantum numbers.
 
The couplings of the neutral states to gauge bosons and their couplings to a $Z$ boson and another Higgs state, normalized to the SM ones, are given by~\cite{Pilaftsis:1999qt,Carena:2000yi}
\beq
g_{H_iVV}=\cos\beta\,O_{\phi_1i}+\sin\beta\,O_{\phi_2i}\, , \ \  g_{H_iH_jZ}=O_{ai}\left(\cos\beta\,O_{\phi_2j}-\sin\beta\,O_{\phi_1j}\right)-(i\leftrightarrow j)\, ,
\label{eq:CPV-coupl}
\eeq
and they satisfy the sum rules
\beq
\Sigma_{i=1}^3 ~g_{H_iVV}^2=1\, ,\qquad g_{H_kVV}=\varepsilon_{ijk}\,g_{H_iH_jZ}\, ,
\label{eq:CPV-sumrules}
\eeq
so that the $H_iVV$ and $H_iH_jZ$ couplings are complementary, as in the CP--conserving case, but all three states can now couple to $VV$ pairs. The couplings to fermions have both scalar and pseudoscalar components,
\beq
{\cal L}_{H_iff}=-\frac{m_f}{v}\,\bar f\left(g^S_{H_iff}+i\gamma_5\,g^P_{H_iff}\right)f\,H_i\, ,
\label{eq:CPV-Yuk}
\eeq
with, at tree level, $g^S_{H_iuu}\!=\!O_{\phi_2i}/\sin\beta$ and $g^P_{H_iuu}\!=\!-\!O_{ai}\cot\beta$ for up--type quarks and $g^S_{H_idd}=O_{\phi_1i}/\cos\beta$ and $g^P_{H_idd}\!=\!-\!O_{ai}\tan\beta$ for down--type fermions. The threshold corrections $\Delta_b$ of eq.~(\ref{Delb}) become complex, and modify both components of the $b$--quark Yukawa couplings and introduce additional CP--violating effects at large $\tb$~\cite{Carena:2000yi}. The calculation of the masses, mixing and couplings, including higher--order corrections with complex parameters, is implemented in codes such as {\tt CPsuperH}~\cite{Lee:2003nta} and {\tt FeynHiggs}~\cite{FeynHiggs,Heinemeyer:1998np,Degrassi:2002fi,Bahl:2018qog}.

The CP--violating phases of eq.~(\ref{eq:CPV-phases}) contribute to the electric dipole moments (EDMs) of the electron, the neutron and the heavy atoms~\cite{Pilaftsis:1999qt,Carena:2000yi}. At one loop, the EDMs are generated by diagrams involving the sfermions of the first two generations and the charginos, neutralinos or gluinos; with phases of order one and sparticles masses of a few hundred GeV, they exceed the experimental limits by orders of magnitude, which is the so--called SUSY CP problem. The constraints can be evaded if the phases are small, if the first two generations of sfermions are heavy, or through cancellations among the different contributions. 

The phases of the third--generation trilinear couplings, which are the most relevant for the Higgs sector, enter only at two loops, through the Barr--Zee type diagrams involving third--generation sfermion loops and the exchange of a Higgs boson and a photon~\cite{BarrZee,Chang:1998uc}; these contributions are enhanced at large $\tb$ and for light Higgs bosons, and they are now strongly constrained by the limit on the electron EDM from the ACME and JILA experiments~\cite{ACME:2018yjb,Roussy:2022cmp}. A combined analysis of the Higgs mass and of the EDMs of the electron, the neutron and the proton, with all the CP--violating phases of order one, shows that only heavy sparticles, with masses of several TeV, can simultaneously reproduce $M_h\approx125$ GeV and satisfy the EDM limits; in these regions, the EDMs are the most sensitive probes of the heavy SUSY particles~\cite{Ibrahim:2026edm}. 

\begin{figure}[!h]
\centering
\vspace*{-3mm}
\includegraphics[height=0.420\textwidth]{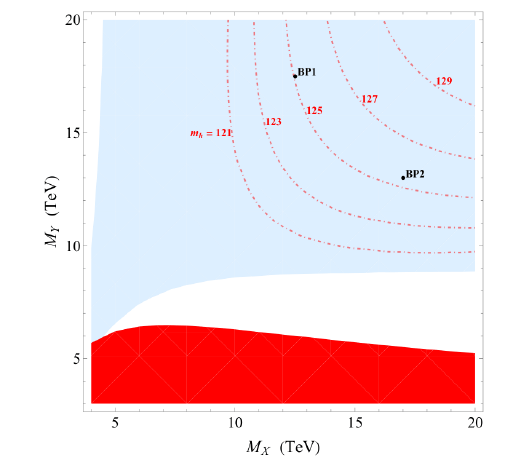}\hspace*{0.025\textwidth}
\includegraphics[height=0.420\textwidth]{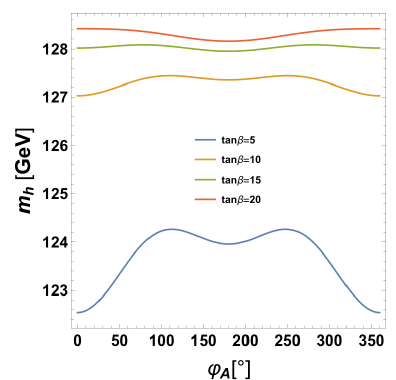}
\vspace*{-1mm}
\caption{Left: regions of the $[M_X,M_Y]$ plane of sfermion soft masses allowed by the electron EDM (blue) and excluded by the neutron EDM (red), with contours of the lightest Higgs mass (red dot--dashed), for $\tb=10$, $|\mu|=0.5$ TeV and CP--violating phases of order one~\cite{Ibrahim:2026edm}. Right: the mass of the lightest Higgs boson as a function of the phase $\varphi_A$ of the trilinear coupling, for $|A|=|\mu|=2M_S$, $M_S=5$ TeV, $M_{H^\pm}=500$ GeV and $\tb=5,10,15$ and 20, obtained in the effective field theory approach~\cite{Murphy:2019qpm}. }
\label{fig:CPV-light}
\vspace*{-3mm}
\end{figure}

This is illustrated in the left panel of Fig.~\ref{fig:CPV-light}, where the regions of the plane formed by the soft masses $M_X$ and $M_Y$ of the third-- and first/second--generation sfermions that are allowed by the limit on the electron EDM are shown in blue, those excluded by the neutron EDM in red, and the contours of the lightest Higgs mass by red dot--dashed lines, for $\tb=10$, $|\mu|=0.5$ TeV and CP--violating phases of order one: the measured value $M_h\approx125$ GeV and the EDM limits are simultaneously satisfied for sfermion masses of order 10--20 TeV, as for the two benchmark points indicated~\cite{Ibrahim:2026edm}.

\underline{Higgs phenomenology and the CPX scenario}. 

Before the LHC, the most studied benchmark was the CPX scenario~\cite{Carena:2000ks}, designed to maximize the CP--violating effects in the Higgs sector, with $M_{\tilde Q}\!=\!M_{\tilde t}\!=\!M_{\tilde b}\!=\!M_S$, $|\mu|\!=\!4M_S$, $|A_t|\!=\!|A_b|\!=\!2M_S$, $|M_3|\!=\!1\,$TeV and the phases ${\rm arg}(A_t)\!=\!{\rm arg}(A_b)\!=\!{\rm arg}(M_3)\!=\!90^\circ$. In this scenario, the lightest state $H_1$ can be dominantly CP--odd, with suppressed couplings to the $Z$ boson, while the heavier $H_2$ decays into $H_1H_1$ pairs. The combined LEP searches could therefore not exclude a light $H_1$ with a mass of about 30--50 GeV for $\tb\approx3$--10, the so--called LEP holes~\cite{LEP-CPX}. These regions have since been probed by the searches at the Tevatron and the LHC, in particular in the channels $H_2\to H_1H_1$, and are disfavored by the measured properties of the observed Higgs, to be identified with a mostly CP--even state.

With the measured Higgs mass of 125 GeV, which requires multi--TeV stops in the MSSM, the CP--violating effects largely decouple from the lightest state $H_1$, which is SM--like and mostly CP--even, as required by the measurements of its CP properties discussed previously. The CP phases nevertheless affect its mass through the radiative corrections: in a heavy SUSY scenario treated in an effective field theory approach, in which the MSSM is matched at the scale $M_S$ onto a low--energy 2HDM with complex couplings and with both doublets coupling to up-- and down--type fermions, and the parameters are evolved down with two--loop renormalization group equations, the dependence of $M_{H_1}$ on the phases can reach a couple of GeV, and the CP composition of the neutral states can be computed precisely~\cite{Murphy:2019qpm}. 

An analysis of the Higgs couplings and of the EDMs in the CP--violating MSSM with the LHC data has shown that the CP--odd admixture of the SM--like state is strongly constrained, while large phases remain possible in the heavy Higgs sector~\cite{Arbey:2014msa}. The phase dependence of the lightest Higgs mass is illustrated in the right panel of Fig.~\ref{fig:CPV-light} for $|A|=|\mu|=2M_S$, $M_S=5$ TeV and $M_{H^\pm}=500$ GeV: for $\tb=5$, $M_{H_1}$ varies by almost 2 GeV when the phase $\varphi_A$ of the trilinear coupling is varied, while the dependence becomes very weak for larger $\tb$ values, for which the tree--level contribution dominates~\cite{Murphy:2019qpm}.

For soft SUSY--breaking scales of a few TeV and a charged Higgs mass of a few hundred GeV, the CP--violating effects decouple from the light Higgs boson but can be significant in the heavy Higgs sector, while the constraints from the EDMs and other low--energy observables are satisfied thanks to the heavy sparticles~\cite{Carena:2015uoe}. The two heavy neutral states $H_2$ and $H_3$, which are close in mass in the decoupling regime, can then mix strongly: when their mass difference is comparable to their total widths, the CP--violating self--energy effects lead to a resonant enhancement of the mixing and of the CP--violating observables~\cite{Pilaftsis:1997dr}. To illustrate this possibility, new benchmark scenarios, called CPX4LHC, have been proposed, in which the masses of $H_2$ and $H_3$ and their CP properties depend significantly on the phase of $A_t$, their mass difference being of the order of a few GeV~\cite{Carena:2015uoe}. 

\begin{figure}[!h]
\centering
\vspace*{-2mm}
\begin{minipage}[c]{0.50\textwidth}\centering\includegraphics[width=\textwidth]{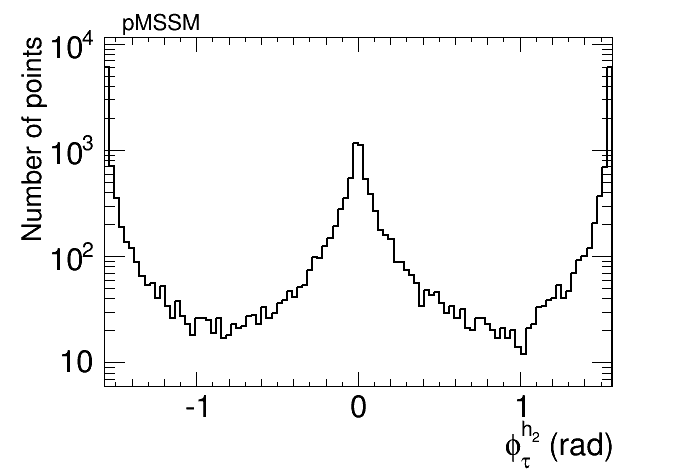}\end{minipage}
\begin{minipage}[c]{0.42\textwidth}\centering\includegraphics[width=\textwidth]{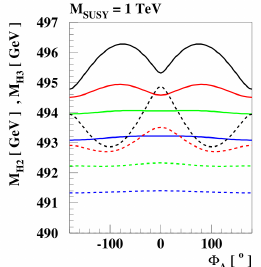}~~~~\end{minipage}
\caption{Left: distribution of the CP--violating phase $\phi_\tau^{H_2}$ of the coupling of the second neutral Higgs to $\tau$ leptons in a scan of the pMSSM, after imposing the EDM, flavor, dark matter and Higgs constraints~\cite{Arbey:2014msa}. Right: the masses of the heavy neutral states $H_3$ (solid lines) and $H_2$ (dashed lines) as functions of the phase $\Phi_A$ of the trilinear coupling, for $M_{H^\pm}\!=\frac12 M_S\!=\!500\,$GeV and $\tb\!=\!5,10,30$ and 50 (black, red, green and blue lines)~\cite{Carena:2015uoe}.}
\label{fig:CPV-heavy}
\vspace*{-2mm}
\end{figure}

The two aspects are illustrated in Fig.~\ref{fig:CPV-heavy}. In the left panel, the distribution of the CP--violating phase $\phi_\tau^{H_2}$ of the $H_2\tau^+\tau^-$ coupling in a scan of the pMSSM, with all the EDM, flavor, dark matter and Higgs constraints imposed, is peaked at the CP--conserving value but extends to $|\phi_\tau^{H_2}|\approx\pi/2$, i.e.\ to maximal CP violation in the heavy Higgs couplings~\cite{Arbey:2014msa}. In the right panel, the masses of $H_2$ and $H_3$ are shown as functions of the phase $\Phi_A$ of the trilinear coupling in a CPX4LHC scenario with $M_S=1$ TeV and $M_{H^\pm}=500$ GeV: the difference $M_{H_3}-M_{H_2}$ is minimal, below 1 GeV, in the CP--conserving cases $\Phi_A=0^\circ$ and $180^\circ$, and maximal, about 3 GeV, for $\Phi_A=\pm90^\circ$, so that its measurement would be an indirect probe of CP violation~\cite{Carena:2015uoe}.

As for the LHC phenomenology, the production of the heavy neutral states proceeds as in the CP--conserving MSSM, through gluon fusion and associated production with heavy quarks, both the scalar and the pseudoscalar components of their Yukawa couplings contributing; they decay mostly into $\tau^+\tau^-$, $b\bar b$ and $t\bar t$ pairs. The CP--violating effects can be probed in several ways. First, the resonant mixing of the nearly degenerate $H_2$ and $H_3$ states modifies the line shape of the $\tau^+\tau^-$ or $t\bar t$ invariant mass distributions. Second, CP--odd observables built from the polarizations of the final state fermions, such as the spin correlations of the $\tau$ leptons or of the top quarks, or CP asymmetries between processes and their conjugates, can reveal CP violation directly. Third, decays such as $H_{2,3}\to ZH_1$ and $H^\pm\to W^\pm H_1$, which are suppressed in the CP--conserving decoupling regime, can be enhanced. In practice, the LHC searches for heavy MSSM Higgs bosons have been interpreted in CP--violating benchmark scenarios, and the CP--odd admixture of the SM--like Higgs boson is directly constrained by the measurements of the CP properties of its couplings to $\tau$ leptons and top quarks discussed previously. 



\subsubsection{The next--to--minimal supersymmetric SM}
\label{sec:NMSSM-sub}\label{sec:NMSSM}

The NMSSM, in which the spectrum of the MSSM is extended by one singlet superfield, has gained a renewed interest in the last two decades for three main reasons. First, it solves in a natural and elegant way the so--called $\mu$ problem of the MSSM~\cite{Nilles:1982mp,Frere:1983ag,Kim:1983dt}, as the $\mu$ parameter is linked to the vev acquired by the singlet Higgs field, generating a $\mu$ value close to the SUSY--breaking scale. Second, it is less fine--tuned, as the mass of the SM--like Higgs boson receives an additional contribution at tree level, so that a not too large SUSY scale is needed to raise it to the measured value of 125 GeV~\cite{Cao:2012fz}. Finally, as the Higgs and neutralino sectors are enlarged, the present constraints from the LHC and DM searches are less severe than in the MSSM. For reviews of the NMSSM, see Refs.~\cite{Ellwanger:2009dp,Maniatis:2009re}.

\underline{The NMSSM Higgs and neutralino sectors}. 

In the NMSSM with a scale--invariant superpotential, a gauge--singlet superfield $\widehat S$ is introduced, and the superpotential reads
\beq
{\cal W} = \sum_{i,j} \left[ - Y^u_{ij} \, {\widehat {u}}_{Ri} \widehat{\Phi}_2 \cdot {\widehat{ Q}}_j+ Y^d_{ij} \, {\widehat{ d}}_{Ri} \widehat{\Phi}_1 \cdot {\widehat{ Q}}_j+Y^\ell_{ij} \,{\widehat{\ell}}_{Ri} \widehat{\Phi}_1 \cdot {\widehat{ L}}_j \right] + \lambda \widehat{S} \widehat{\Phi}_2 \cdot \widehat{\Phi}_1 + \frac{\kappa}{3} \, \widehat{S}^3\, ,
\label{eq:NMSSM-W}
\eeq
where the term $\mu\widehat\Phi_2\cdot\widehat\Phi_1$ of the MSSM has been replaced by the coupling of the singlet to the two Higgs doublets, and the cubic singlet self--coupling avoids an unwanted Peccei--Quinn symmetry. The soft SUSY--breaking Higgs potential has additional terms besides those of the MSSM,
\beq
-{\cal L}_{\rm soft}^{\rm Higgs}= -{\cal L}_{\rm soft}^{\rm MSSM}+ m_{S}^2| S |^2 + \left( \lambda A_\lambda \Phi_2\cdot \Phi_1 S + \frac13 \kappa A_\kappa S^3 + {\rm h.c.}\right) .
\label{eq:NMSSM-soft}
\eeq
When the singlet field acquires a vev $v_S$, together with the doublets, an effective $\mu$ parameter is generated, $\mu_{\rm eff}= \lambda v_S$, which is naturally of the order of the SUSY--breaking scale. The Higgs sector is then described, at tree level, by the six parameters
\beq
\lambda\, , \ \kappa\, , \ \tb = v_2/v_1\, , \ \mu_{\rm eff}=\lambda v_S\, , \ A_{\kappa}\, , \ M_A^2= {2\mu_{\rm eff} (A_{\lambda}+\kappa v_S)}/{\sin 2\beta}\, ,
\label{eq:NMSSM-par}
\eeq
where $M_A$ is the mass of the doublet--like CP--odd state in the absence of mixing with the singlet. In the following, we use the normalization of Ref.~\cite{Ellwanger:2009dp}, in which $v^2=v_1^2+v_2^2\simeq(174~{\rm GeV})^2$. It is convenient to rotate the two doublets into the Higgs basis, $H_1=\cos\beta \Phi_2+\varepsilon \sin \beta \Phi_1^*$ and $H_2=\sin \beta \Phi_2+\varepsilon \cos\beta \Phi_1^*$, with $\varepsilon$ the antisymmetric tensor, so that only $H_2$ acquires a vev and contains the Goldstone bosons~\cite{Ellwanger:2009dp},
\beq
H_1=\left( \begin{array}{c} H^+ \\ \frac{1}{\sqrt{2}}(H_1^0+i P_1^0)\end{array}\right),\
H_2=\left(\begin{array}{c}G^+ \\ v+\frac{1}{\sqrt{2}}(H_2^0 +iG^0)\end{array}\right),\
S = v_S +\frac{1}{\sqrt{2}} \left( H_3^0 +i P_2^0 \right).
\eeq
In the basis $(H_1^0,H_2^0,H_3^0)$, the elements of the $3\!\times\!3$ symmetric  mass matrix ${\cal M}^2_S$ read
\bea
{\cal M}_{11}^2 &=& M^2_A + (M^2_Z -\lambda^2 v^2) \sin^2 2\beta, \qquad {\cal M}_{12}^2 = -\frac{1}{2}(M^2_Z-\lambda^2 v^2) \sin4\beta, \nonumber \\
{\cal M}_{13}^2 &=& -\left( \frac{M^2_A \sin2\beta}{2\mu_{\rm eff}}+\kappa v_S \right) \lambda v \cos2\beta, \qquad {\cal M}_{22}^2 = M_Z^2\cos^2 2\beta +\lambda^2v^2\sin^2 2\beta, \nonumber \\
{\cal M}_{23}^2 &=& 2\lambda \mu_{\rm eff} v \left[1- \left (\frac{M_A \sin2\beta}{2\mu_{\rm eff}} \right)^2 -\frac{\kappa}{2\lambda}\sin2\beta \right], \nonumber \\
{\cal M}_{33}^2 &=& \frac{1}{4}\lambda^2 v^2 \left( \frac{M_A \sin2\beta}{\mu_{\rm eff}} \right)^2 +\kappa v_S A_{\kappa}+4(\kappa v_S)^2 -\frac{1}{2}\lambda\kappa v^2 \sin 2\beta\, .
\label{eq:NMSSM-MS}
\eea
The CP--even mass eigenstates $H_{1,2,3}$, ordered in mass, are obtained with a $3\times3$ orthogonal matrix, $H_{i} = \sum_j S_{ij} H_j^0$. In the basis $(P_1^0,P_2^0)$, after the Goldstone boson has been removed, the CP--odd mass matrix reads
\beq
{\cal M}^2_P=\left( \begin{array}{cc}
M_A^2 & \lambda v \left(\frac{M_A^2}{2 \mu_{\rm eff}}\sin 2\beta-3 \kappa v_S\right) \\
\lambda v \left(\frac{M_A^2}{2 \mu_{\rm eff}}\sin 2\beta-3 \kappa v_S\right) & \lambda^2 v^2 \sin 2\beta \left(\frac{M_A^2}{4 \mu_{\rm eff}^2}\sin 2\beta+\frac{3 \kappa}{2 \lambda}\right)-3 \kappa A_\kappa v_S
\end{array} \right) ,
\label{eq:NMSSM-MP}
\eeq
and its diagonalization gives the two CP--odd states $A_{1,2}$, while the charged Higgs mass is $M_{H^\pm}^2=M_A^2+M_W^2-\lambda^2v^2$. The spectrum thus contains three CP--even, two CP--odd and a pair of charged Higgs bosons. The doublet--like states $H_3$ (or $H_2$), $A_2$ and $H^\pm$ have masses of order $M_A$, as in the MSSM, while the masses of the singlet--like states are controlled by $\kappa v_S$ and $A_\kappa$ and can be much smaller. 

The SM--like Higgs boson is the state dominantly made of $H_2^0$, which can be either $H_1$ or $H_2$. Ignoring the mixing with the other states, its mass squared is given by ${\cal M}^2_{22}$ and receives, compared to the MSSM, the additional tree--level contribution $\lambda^2 v^2 \sin^2 2\beta$, which is largest for small $\tb$ values. For $\lambda\approx0.6$--0.7, the largest values compatible with perturbativity up to the GUT scale, and $\tb\approx2$, a mass of 125 GeV can be obtained with moderate radiative corrections, i.e.\ with stop masses below or close to the TeV scale; larger $\lambda$ values, as in the so--called $\lambda$--SUSY scenario, would require new physics below the grand unification scale~\cite{Barbieri:2006dq}. In addition, the mixing with a lighter singlet--like state pushes the mass of the SM--like state upward, while the mixing with a heavier one reduces it.

Turning to the superparticle spectrum, while charginos and gluino are not altered, the singlino $\tilde S$ mixes with the bino, the neutral wino and higgsinos to form five neutralinos. In the basis $\psi^0= (-i\tilde{B}, -i\tilde{W}^3, \tilde{H}_2^0, \tilde{H}_1^0, \tilde{S})$, with $\tilde H_2^0$ and $\tilde H_1^0$ the higgsinos of the doublets coupling to up-- and down--type fermions, the symmetric neutralino mass becomes $5\times 5$ by getting an additional line (and column) $(0, 0, -\lambda v_1,   -\lambda v_2,   2\kappa v_S)$ ~\cite{Ellwanger:2009dp}  compared to the $4\times4$ MSSM case. It is diagonalized by a unitary matrix $Z$, giving the mass eigenstates $\chi_i^0 = \sum_{j} Z_{ij} \psi^0_j$, with $\chi_1^0$ the lightest neutralino and DM candidate. The mass of the singlino--like state is approximately $2\kappa v_S=2\kappa\mu_{\rm eff}/\lambda$, and it can be the LSP when $\kappa$ is small compared to $\lambda$. The properties of the other superparticles are the same as in the MSSM, except for their couplings to the singlet and singlino fields; as in the MSSM case, we assume that the sfermions are heavy and concentrate on the Higgs and eventually the neutralino sectors.

Note that a singlino--like LSP leads to a phenomenology that is very different from that of the MSSM. If the coupling $\lambda$ is small, the singlino couples very weakly to all other particles, and the superparticles decay first into the next--to--lightest SUSY particle, generally the neutralino $\chi_2^0$, which then decays into the singlino through $\chi_2^0\to\chi_1^0+Z, H_i, A_i$. The missing transverse energy is then reduced if the singlino is light, and for very small couplings the $\chi_2^0$ is long--lived, leading to displaced vertices; in both cases, the experimental limits on the superparticles are weakened. A singlino--like LSP also has a different DM phenomenology~\cite{Belanger:2005kh,Gunion:2005rw}: the light singlet--like states $H_1$ and $A_1$ can serve as $s$--channel portals in the annihilation $\chi_1^0 \chi_1^0 \to H_i, H_i \to f\bar f$, and new annihilation channels such as $\chi_1^0 \chi_1^0 \to A_1 A_1, H_1H_1, H_1 H_2$ open up, besides the channels into gauge boson pairs mediated by the charginos and the other neutralinos, which require a sufficient mass splitting to avoid too efficient co--annihilation.

\underline{NMSSM Higgs phenomenology}. 

In a large part of the parameter space, the Higgs sector of the NMSSM reduces to that of the MSSM~\cite{Espinosa:1991gr,Ellwanger:1993hn,Elliott:1993bs,Ellwanger:1996gw,Miller:2003ay,Barger:2006dh,King:2012is}. The most interesting new possibility is that one of the neutral Higgs bosons, the CP--even $H_1$ or the CP--odd $A_1$, is light and singlet--like, with a mass of a few GeV to a few tens of GeV~\cite{Ellwanger:2005uu,Dermisek:2005ar,Djouadi:2008uw}, which had important consequences for the Higgs searches at LEP2. A singlet--like $H_1$ has suppressed couplings to the $Z$ boson, so that the cross section for $e^+e^-\to ZH_1$ is reduced by its doublet component squared, $\xi^2=g^2_{H_1 ZZ}$, while the heavier states are not produced; the LEP limits on $\xi^2$ as a function of the Higgs mass~\cite{LEPHiggs} then allow for an $H_1$ state with a mass well below 114 GeV. 

In addition, even a SM--like $h$ boson could have escaped detection at LEP2 if it decays dominantly into a pair of light pseudoscalars, $h \to A_1 A_1$, as the standard searches in the $b\bar b$ and $\tau\tau$ channels then lose their sensitivity. In particular, if $M_{A_1}<2m_b$, the $A_1$ boson decays dominantly into $\tau^+\tau^-$ pairs, leading to the interesting $h\to A_1 A_1\to4\tau$ topology which was only weakly constrained by LEP. This scenario, in which a SM--like Higgs with a mass of about 100 GeV is compatible with the LEP data and requires little fine--tuning, has been called the ``ideal Higgs'' scenario~\cite{Dermisek:2005ar}; it was subsequently constrained by the dedicated searches for $e^+e^-\to Z h\to Z +4\tau$~\cite{ALEPH:2010aw}.

\begin{figure}[!h]
\centering
\vspace*{-13.2cm}
\includegraphics[height=0.21\textwidth]{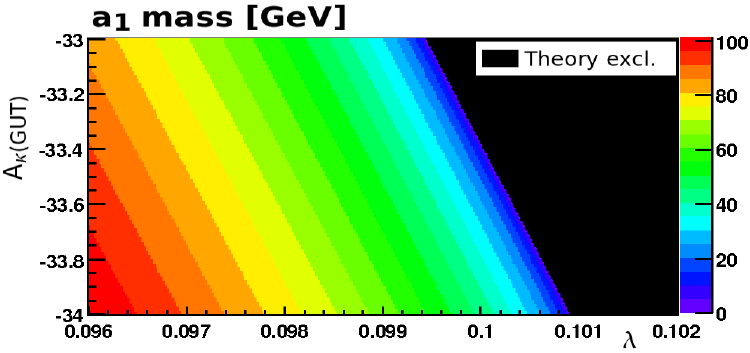}\hspace*{0.025\textwidth}\includegraphics[height=0.99\textwidth]{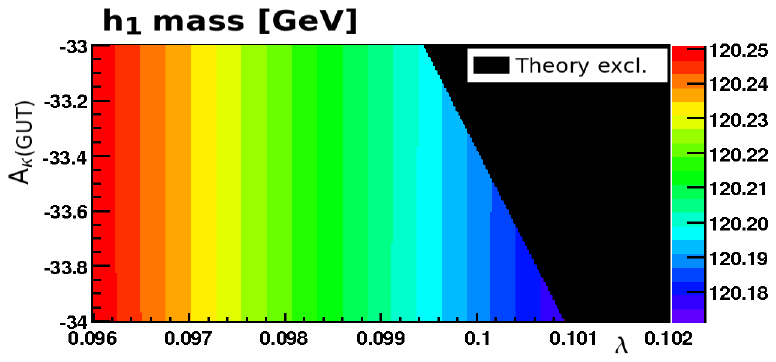}\\[-12.5cm]
\includegraphics[height=0.21\textwidth]{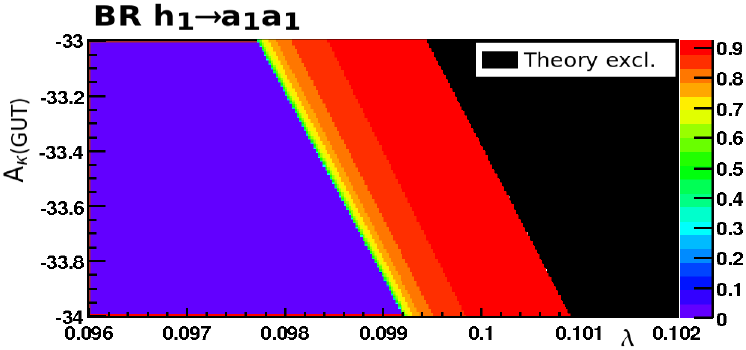}\hspace*{0.025\textwidth}
\includegraphics[height=0.99\textwidth]{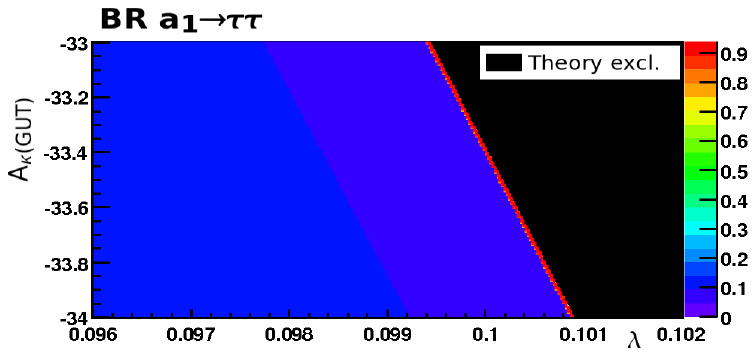}\\[-.0cm]
\vspace*{2mm}
\caption{Top: The mass of the lightest CP--odd Higgs boson $A_1$ (left) and $H_1$ (right) and bottom: the branching ratio of the decay $H_{\rm SM} \to A_1 A_1$ (left)  and $A_1 \to \tau^+ \tau^-$ (right)  in the plane $[\lambda,A_\kappa]$ for an NMSSM benchmark scenario with $\tb=10$ and a heavy SUSY spectrum; the black region is theoretically excluded.
From Ref.~\cite{Djouadi:2008uw}.}
\label{fig:NMSSM-a1}
\vspace*{-4mm}
\end{figure}

The possibility of a light $A_1$ with a dominant $H_{\rm SM} \to A_1A_1$ decay is illustrated in Fig.~\ref{fig:NMSSM-a1} for one of the NMSSM benchmark scenarios proposed for the LHC in Ref.~\cite{Djouadi:2008uw}, with $\tb=10$ and a heavy SUSY spectrum: in the plane formed by the coupling $\lambda$ and the trilinear coupling $A_\kappa$ at the GUT scale, the $A_1$ mass (left) decreases from about 100 GeV to a few GeV when $\lambda$ increases, before the theoretically excluded region where the $A_1$ mass squared becomes negative, and the branching ratio of the decay $H_{\rm SM} \to A_1A_1$ (right) jumps to 80--90\% as soon as this channel is kinematically open.

\begin{figure}[!h]
\centering
\includegraphics[height=0.343\textwidth]{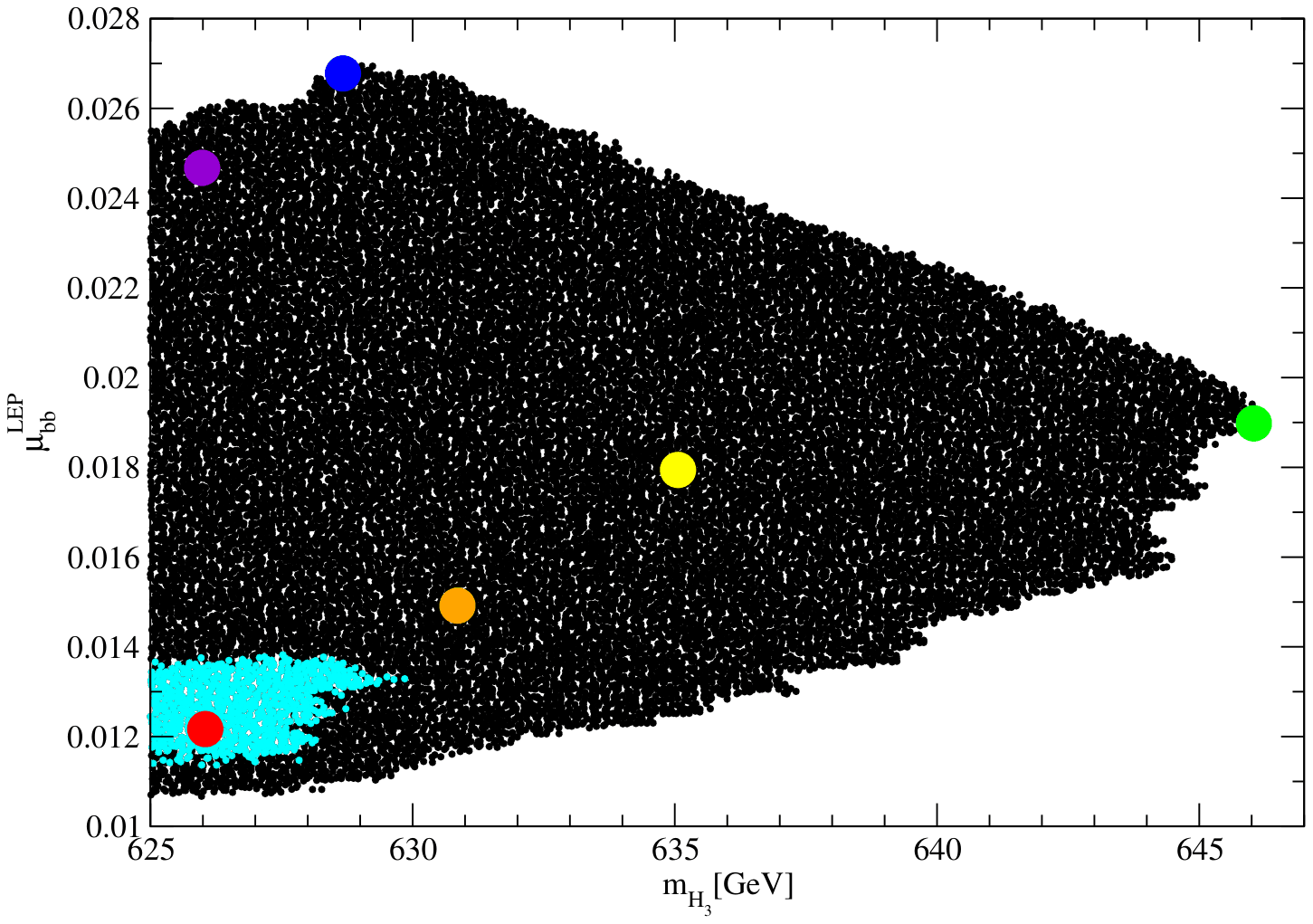}\hspace*{0.025\textwidth}\includegraphics[height=0.343\textwidth]{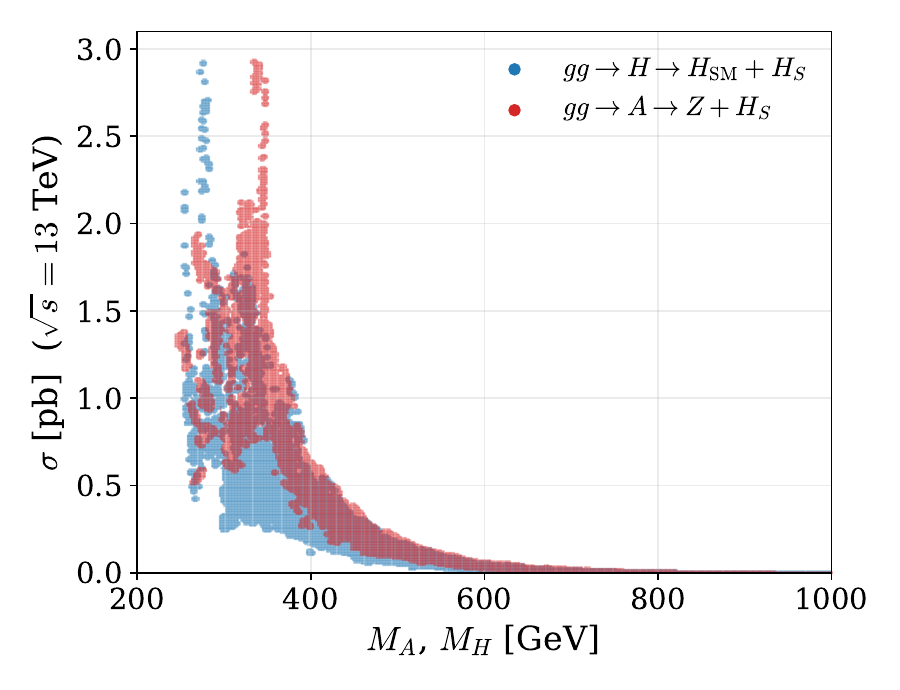}
\caption{Left: signal strength of the 95 GeV NMSSM state $H_1$ in the LEP channel $e^+e^-\to Z H_1\to Zb\bar b$ as a function of the mass of the heavy $H_3$ state, for points that fit the 95 GeV diphoton and the 650 GeV $\gamma\gamma b\bar b$ excesses at the LHC; the colored dots are benchmark points~\cite{Ellwanger:2023zjc}. Right: cross sections at the 13 TeV LHC for the cascades $gg\to A\to Z+H_S$ (red) and $gg\to H\to H_{\rm SM}+H_S$ (blue) as functions of $M_A$ and $M_H$, for NMSSM points with a light singlet--like state $H_S$ (redrawn from the two panels of Ref.~\cite{Ellwanger:2015uaz}, cut at 1 TeV; the color code of the original figures, which indicates the NMSSM contribution to the mass of the SM--like Higgs boson, is not reproduced).}
\label{fig:NMSSM-cascades}
\vspace*{-6mm}
\end{figure}

Finally, it is interesting to recall that a $2.3\sigma$ excess was observed at LEP2 in the search for $e^+e^-\to Z + {\rm Higgs} \to Zb\bar b$ for a Higgs mass of about 98 GeV, with a signal strength of about 10--20\% of that of a SM Higgs boson~\cite{LEPHiggs}. This is precisely what is expected for a singlet--like $H_1$ state with a doublet component of 10--20\%, the SM--like Higgs boson being then $H_2$, a configuration that is natural in the NMSSM. When the excess at 650 GeV discussed in \S\ref{sec:NMSSM-searches} is required in addition, the situation is different: as shown in the left panel of Fig.~\ref{fig:NMSSM-cascades}, for the NMSSM points that fit both the 95 GeV diphoton and the 650 GeV excesses, the LEP signal strength of $H_1$ remains below about 0.03, well below the LEP excess~\cite{Ellwanger:2023zjc}.

At the LHC, the observed Higgs boson can be either $H_1$ or $H_2$, and its couplings must be close to those of the SM Higgs boson, which requires a small singlet admixture and a heavy doublet sector, close to the decoupling limit, or alignment without decoupling, possible for $\lambda\approx0.6$--0.7 and small $\tb$~\cite{Carena:2015moc}. The NMSSM nevertheless allows for small deviations that can differ from those of the MSSM: for instance, the mixing with the singlet can reduce the coupling of the SM--like state to $b$ quarks and thus its total width, enhancing the branching ratios into the other final states, in particular into photon pairs~\cite{Ellwanger:2011sk}.

The light singlet--like states can be produced directly through their small doublet components, in gluon fusion and in association with $b$ quarks, but their most promising production channel is in the decays of the observed Higgs boson, $H_{\rm SM} \to A_1 A_1$ and $H_{\rm SM }\to H_1 H_1$~\cite{Ellwanger:2009dp,Maniatis:2009re}. The light states then decay into the heaviest kinematically accessible fermion pairs, leading to the final state topologies $4b$, $2b2\tau$, $4\tau$, $2b2\mu$ and $2\mu2\tau$ and, for $M_{A_1}\lsim 2m_\tau$, $4\mu$. As the pseudoscalars have no tree--level coupling to $W$, the photonic decays $A_1\to\gamma\gamma$ are generated by the fermion loops only, but they can still be significant for a light $A_1$. The branching ratios of these exotic decays are constrained to be below about 10\% by the global fits of the Higgs signal strengths  and more strongly by the direct searches in the various channels.

The heavy doublet--like states $H_3$, $A_2$ and $H^\pm$ have the same production mechanisms as the heavy MSSM Higgs bosons discussed in \S\ref{sec:SUSY-prod}, but new decay channels into the lighter states can be important, in particular the ``Higgs--to--Higgs'' cascades $H_3 \to H_1 H_2$, $H_3\to H_1 H_1$, $A_2\to A_1 H_i$ and $A_2\to ZH_1$, as well as $H^\pm\to W^\pm A_1$. When these decays are open, the signal rates in the standard MSSM channels $H/A\to\tau\tau$ and $t\bar t$ are reduced, but the cascades provide new signatures with several Higgs bosons in the final state, which give access to the singlet--like states. 
 
The rates for the production of a light singlet--like (noted $H_S$) in the decays of the heavier doublet--like states are illustrated in the right panel of Fig.~\ref{fig:NMSSM-cascades}, from a scan of the NMSSM parameter space in which $H_S$, with a mass below 125 GeV, mixes with the SM--like Higgs (noted $H_{\rm SM}$)and uplifts its mass~\cite{Ellwanger:2015uaz}. The cross sections at $\sqrt s\!=\!13\,$ TeV for the processes $gg\to A_2 \to Z+H_S$ and $gg\to H_3 \to H_{\rm SM}+H_S$ (red and blue points, respectively) can reach 1--3 pb for $A_2/H_3$ masses of order 350 GeV, and decrease rapidly at higher masses, falling below 0.1 pb above 600 GeV. These cascades thus provide a way to discover the singlet--like state, complementary to its direct production.

\subsubsection{Higgs searches at the LHC and some ``excesses'' of events}
\label{sec:NMSSM-searches}

The extensions of the MSSM discussed in this section share three phenomenological features that are absent in the CP--conserving MSSM and that guide the LHC searches: the possible presence of a light Higgs state, lighter than half the mass of the observed Higgs boson; a Higgs state with a mass somewhat below 125 GeV and reduced couplings to SM particles; and heavier Higgs bosons decaying into the lighter ones. We discuss these three options in turn, and then summarize their implications for the CP--violating MSSM and the NMSSM. The relevant searches by ATLAS with the Run~II data are reviewed in detail in Ref.~\cite{ATLAS:2024itc}.

\underline{Light $A_1$ or $H_1$ states and the decays $H_{\rm SM}\to A_1A_1,H_1H_1$}. 

In the NMSSM, the singlet--like pseudoscalar $A_1$ or scalar $H_1$ can be very light, as discussed in \S\ref{sec:NMSSM-sub} and illustrated in Fig.~\ref{fig:NMSSM-a1}, and in the CP--violating MSSM, the lightest state $H_1$ can also be light, as in the CPX scenario. The observed Higgs boson can then decay into pairs of these states, $H_{\rm SM} \to A_1 A_1$, which subsequently decay into the heaviest kinematically accessible fermion pairs, into photons or into gluons, leading to a variety of final states depending on the mass $M_{A_1}$ of the light state. ATLAS and CMS have searched for all these topologies with the Run~II data~\cite{ATLAS:2024itc,Cepeda:2021rql} and an account is a follows.

\begin{figure}[!h]
\centering
\vspace*{-16mm}
\includegraphics[height=0.430\textwidth]{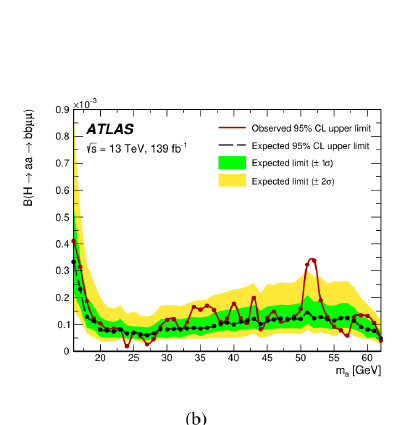}\hspace*{0.025\textwidth}\includegraphics[height=0.400\textwidth]{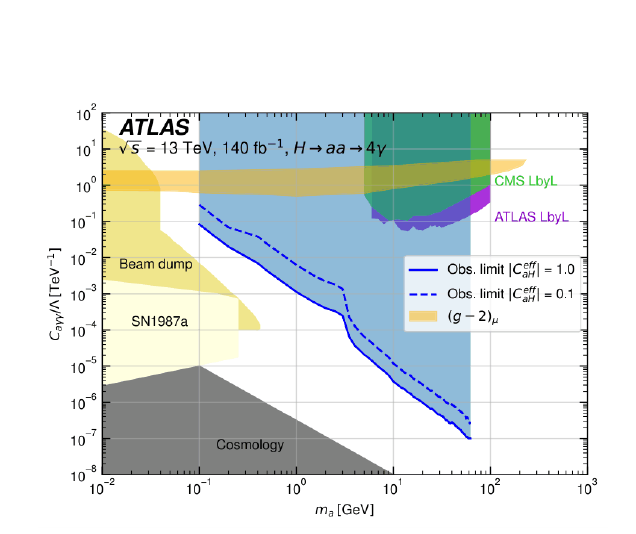}
\vspace*{-2mm}
\caption{Left: observed and expected 95\%CL upper limits on ${\rm BR}(H_{\rm SM} \to A_1 A_1 \to b\bar b\mu^+\mu^-)$ as a function of $M_{A_1}$ from the ATLAS search with 139 fb$^{-1}$. Right: region of the plane formed by the mass of $A_1$ and its effective coupling to photons excluded by the ATLAS search for $H_{\rm SM} \to A_1 A_1 \to4\gamma$ with 140 fb$^{-1}$, compared with other constraints~\cite{ATLAS:2024itc}.}
\label{fig:NMSSM-searches}
\vspace*{-2mm}
\end{figure}

-- For $M_{A_1} \gsim 2m_b$, the dominant final state is $4b$, which has been searched for in the $VH_{\rm SM}$ production mode, the leptonic $W/Z$ decays providing the trigger~\cite{CMS:2024VH4b}; the mixed modes $2b2\tau$ and $2b2\mu$ are smaller but much cleaner, the latter being particularly sensitive as it combines the large $b\bar b$ branching ratio with the excellent dimuon mass resolution: as shown in the left panel of Fig.~\ref{fig:NMSSM-searches}, the ATLAS search with 139 fb$^{-1}$ sets upper limits on ${\rm BR}(H_{\rm SM} \to A_1 A_1 \to b\bar b\mu^+\mu^-)$ of about $(1$--$2)\times10^{-4}$ for $M_{A_1}$ between 20 and 60 GeV.

-- For $2m_\tau \! \lsim \! M_{A_1}\! \lsim 2m_b$, the $A_1$ decays mainly into $\tau$ pairs and the $4\tau$ and $2\mu2\tau$ final states are used, while for very light states, $M_{A_1} \lsim2m_\tau$, the $4\mu$ final state is the most sensitive.

-- Final states with photons, $4\gamma$, $\gamma\gamma jj$ and $\gamma\gamma\tau\tau$~\cite{ATLAS:2024ggtt}, probe light states with enhanced photonic decays, as is the case for a quasi--fermiophobic state or for an axion--like particle; the ATLAS search for $H_{\rm SM} \to A_1 A_1 \to4\gamma$ with 140 fb$^{-1}$ excludes, as shown in the right panel of Fig.~\ref{fig:NMSSM-searches}, a large region of the plane formed by $M_{A_1}$, between 0.1 and 60 GeV, and the effective coupling of $a$ to photons, complementing the beam--dump and astrophysical constraints at low masses.

Since the ratios of the branching ratios of the light state into the various fermions are fixed by their masses in most models, these limits translate into limits on ${\rm BR}(H_{\rm SM} \to A_1 A_1)$ at the level of 10\% or below, which are complemented by the indirect limit on the undetected decays of the observed Higgs boson from the global fit of its couplings. These searches exclude, in particular, a light $H_1$ with dominant $H_2\to H_1H_1$ decays which were left open by LEP in the CPX scenario, constraining the NMSSM parameter space with a light $A_1$.

\underline{A light state near 95 GeV and some excesses of events}. 

A singlet--like state with a mass  below 125 GeV and reduced couplings to SM particles, natural in the NMSSM and possible in the CP--violating MSSM, could explain the mild excesses observed near 95 GeV in three different channels.

-- At LEP, a $2.3\sigma$ local excess was observed in the search for $e^+e^-\to Z {\rm Higgs} \to Zb\bar b$ for a mass of about 98 GeV, with a signal strength $\mu_{b\bar b}\approx0.12$ relative to that of a SM Higgs boson~\cite{LEPHiggs}.

\begin{figure}[!h]
\centering
\includegraphics[height=0.397\textwidth]{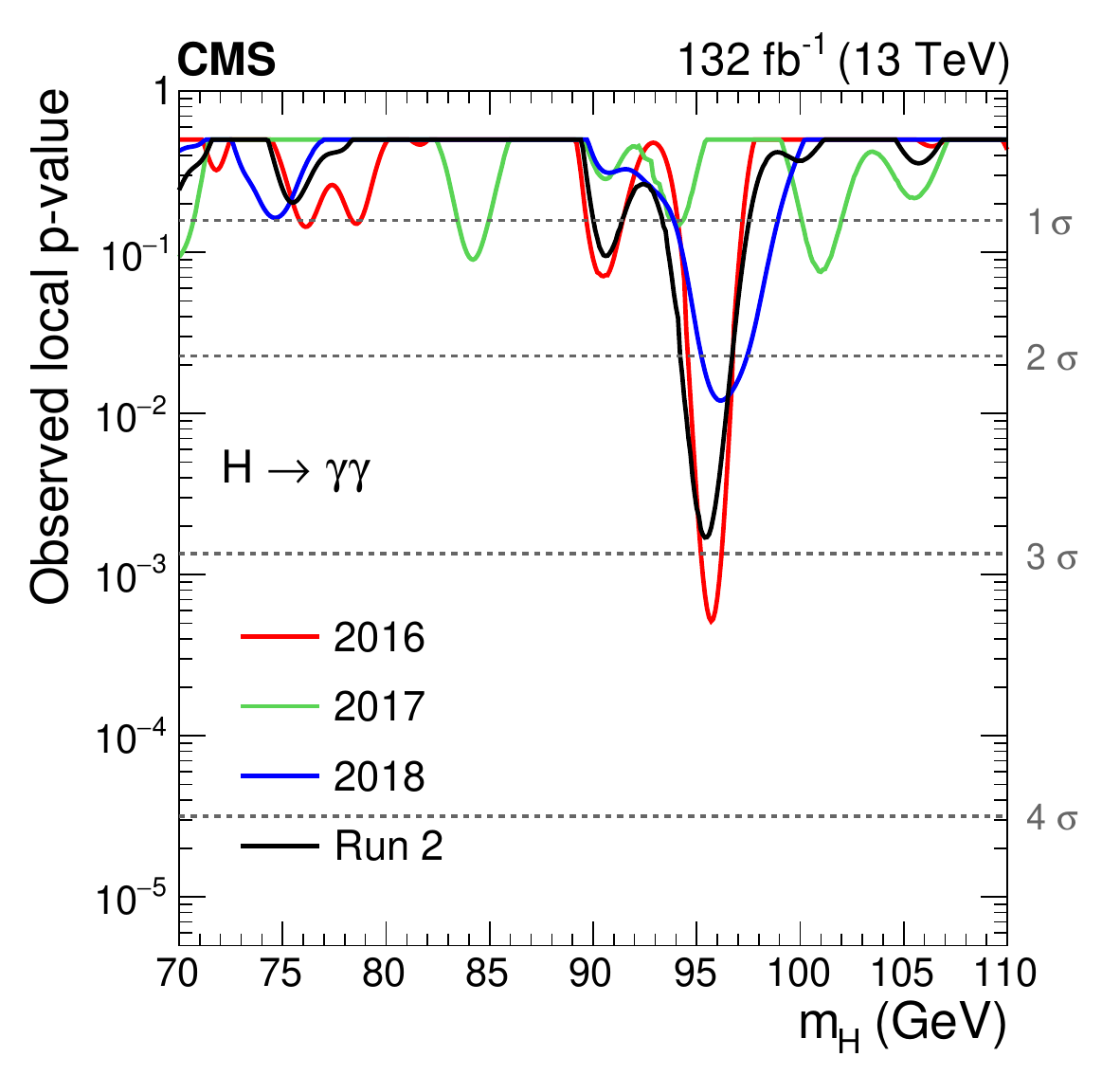}\hspace*{0.025\textwidth}\includegraphics[height=0.397\textwidth]{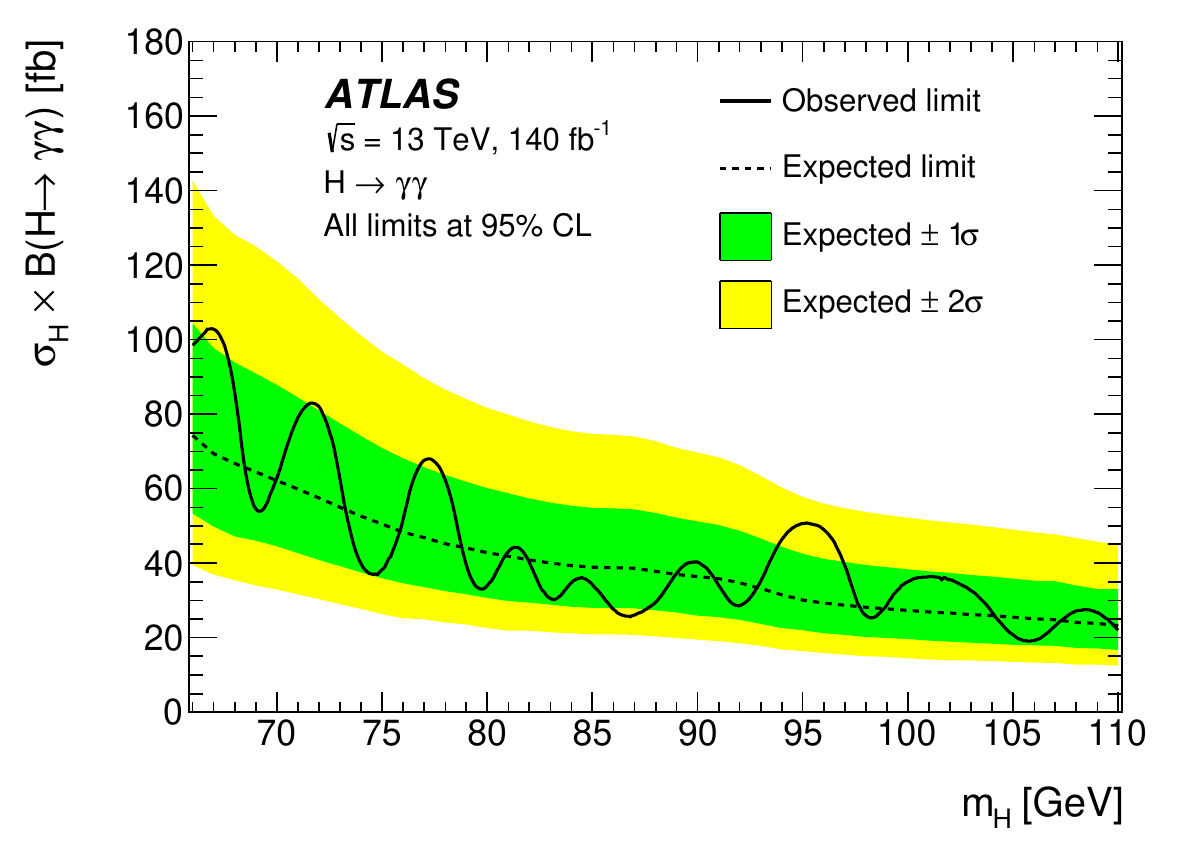}
\caption{Left: observed local $p$--values for an additional SM--like Higgs boson decaying into two photons as a function of its mass, from the CMS analysis of the 2016, 2017 and 2018 data and their combination~\cite{CMS:2024gam95}. Right: observed and expected 95\%CL upper limits on $\sigma\times{\rm BR}(\gamma\gamma)$ as a function of the mass from the ATLAS search with 140 fb$^{-1}$~\cite{ATLAS:2024gam95}.}
\label{fig:95GeV}
\end{figure}

-- CMS has searched for an additional SM--like Higgs boson in the diphoton channel in the mass range 70--110 GeV with the full Run~II data, 132 fb$^{-1}$~\cite{CMS:2024gam95}. The largest deviation from the background is observed at 95.4 GeV, with a local (global) significance of $2.9\sigma$ ($1.3\sigma$), the observed upper limits on $\sigma\times{\rm BR}(\gamma\gamma)$ ranging from 15 to 73 fb. As shown in the left panel of Fig.~\ref{fig:95GeV}, the excess at 95.4 GeV is driven by the 2016 data, where it reaches about $3\sigma$ locally, and is also visible in the 2018 data, at the level of $2\sigma$, but not in the 2017 data; it is consistent with the earlier CMS result combining the 8 and 13 TeV data.

-- ATLAS has performed a similar search with 140 fb$^{-1}$~\cite{ATLAS:2024gam95}, and observes a local excess of $1.7\sigma$ at the same mass of 95.4 GeV. The right panel of Fig.~\ref{fig:95GeV} shows the observed and expected upper limits on $\sigma\times{\rm BR}(\gamma\gamma)$ as a function of the mass: in the 95 GeV region, the observed limit, about 50 fb, lies above the expected one, about 33 fb, by between one and two standard deviations, fluctuations of similar size being also visible at other masses.

-- CMS also observed an excess in the search for $\tau\tau$ resonances, with a local significance of 2.6 to $3.1\sigma$ for a mass of about 100 GeV and $\mu_{\tau\tau}=1.38^{+0.69}_{-0.55}$~\cite{tau-CMS,Boukidi:2025n2hdm}.

The rough combination of the CMS and ATLAS diphoton results gives a local excess of about $3.1\sigma$ and a signal strength $\mu_{\gamma\gamma}=0.24^{+0.09}_{-0.08}$, which corresponds to $\sigma(gg\to\Phi)\times{\rm BR}(\Phi\to\gamma\gamma)\approx26.5^{+9.9}_{-8.8}$ fb at 13 TeV, i.e.\ about one quarter of the rate of a SM--like Higgs boson of the same mass~\cite{Arcadi:2025excesses}. None of these excesses is significant, and their global significances are much lower, but their coincidence in mass is intriguing. In the NMSSM, they can be described by a singlet--like $H_1$ with a doublet component of 10--20\%, the diphoton rate being enhanced by the reduction of the $b\bar b$ width through the mixing, as discussed in \S\ref{sec:NMSSM-sub} and below. Alternatively, the 95 GeV state could be a light pseudoscalar, as in the 2HD+a model of chapter~3: a state $a$ with couplings to fermions only is produced in gluon fusion through the top and bottom quark loops and decays into photons through the same loops, and the observed diphoton rate is obtained for $\sin\theta$ and $\tb$ values that are compatible with all other constraints in the Type I model~\cite{Arcadi:2025excesses}.

 \underline{Heavy to light decays: $pp\to X\to Yh$}. 
 
\begin{figure}[!h]
\centering
\includegraphics[width=0.80\textwidth]{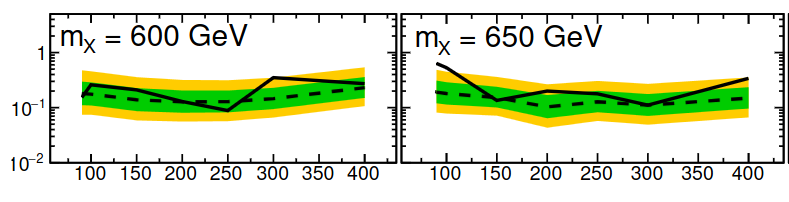}\\[1mm]
\includegraphics[height=0.315\textwidth]{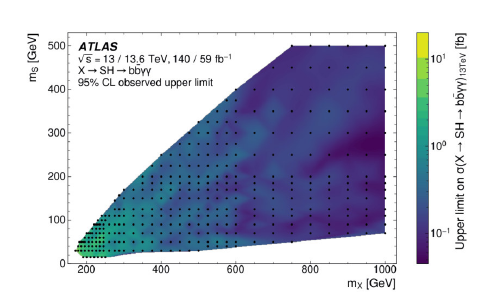}\hspace*{0.025\textwidth}\includegraphics[height=0.3\textwidth]{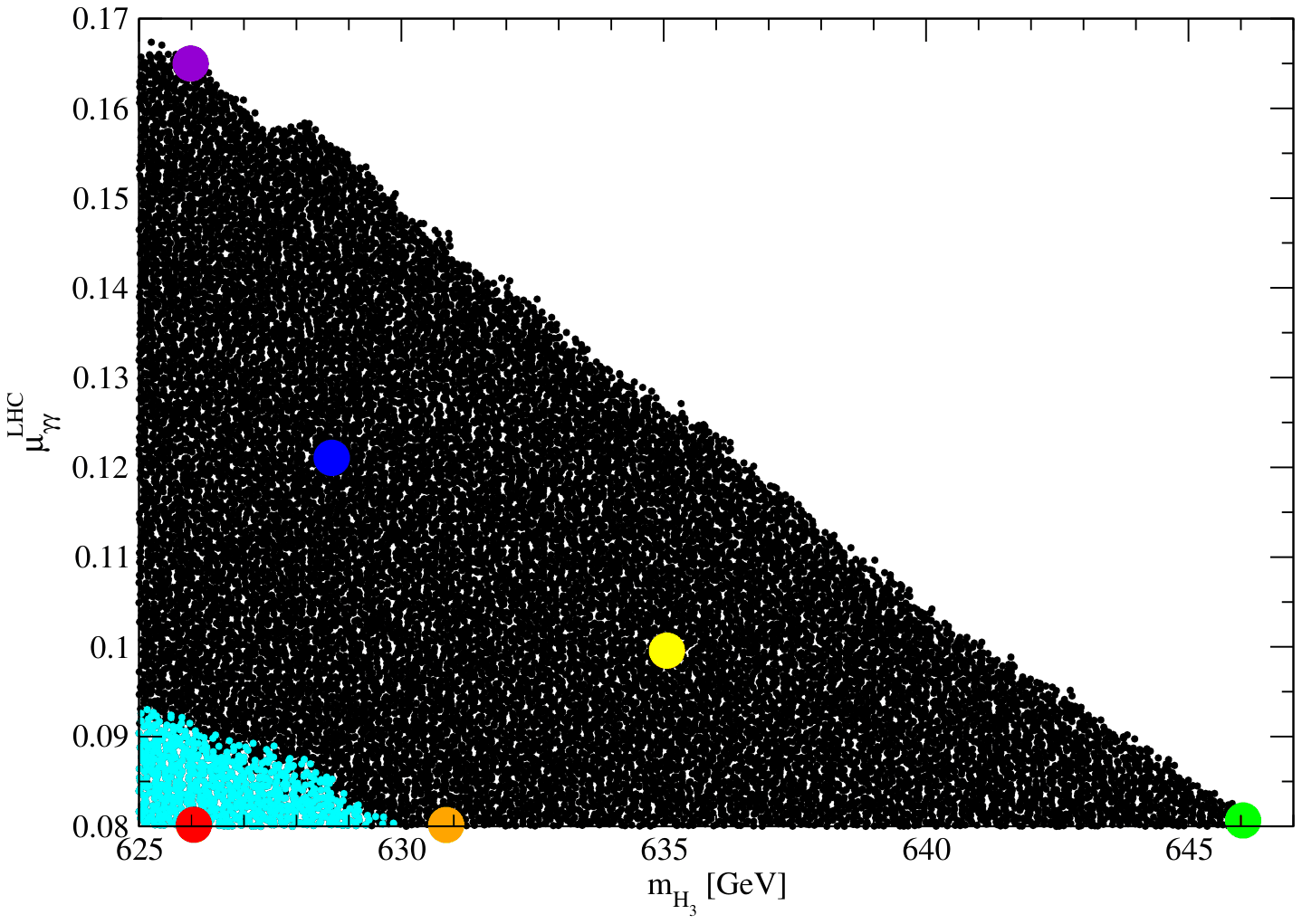}
\caption{Top: observed (solid) and expected (dashed) 95\%CL upper limits on $\sigma(pp\to X\to Yh\to\gamma\gamma b\bar b)$ in fb as a function of $m_Y$ for $M_X=600$ and 650 GeV from the CMS search (subset of the full results)~\cite{CMS:2023boe}. Bottom left: observed 95\%CL upper limits on $\sigma(X\to SH\to b\bar b\gamma\gamma)$ in the $[M_X,M_S]$ plane from the ATLAS search with 199 fb$^{-1}$ at 13 and 13.6 TeV~\cite{ATLAS:2025XSH}. Bottom right: diphoton signal strength of the 95 GeV NMSSM state $H_1$ as a function of $M_{H_3}$ for points fitting the 95 GeV diphoton and the 650 GeV $\gamma\gamma b\bar b$ excesses~\cite{Ellwanger:2023zjc}.}
\label{fig:XYh}
\end{figure}

 The heavier doublet--like states can decay into a lighter singlet--like state and the observed Higgs boson, for instance $H_3\to H_1 H_2$ in the NMSSM, leading to the signature $pp\to X\to Y H_i$ with two different scalars in the final state, which has no equivalent in the CP--conserving MSSM. ATLAS and CMS have searched for this process in the $b\bar bb\bar b$, $b\bar b\tau\tau$ and $b\bar b\gamma\gamma$ final states in the plane $[M_X,m_Y]$, the $b\bar b\gamma\gamma$ channel being the most sensitive at low $m_Y$. Several mild excesses have been reported:

-- CMS observed, in the $X\to Y(\to\gamma\gamma)h(\to b\bar b)$ search, a deviation at $(M_X,m_Y)=(650,90)$ GeV with a local significance of $3.8\sigma$ (below $2.8\sigma$ globally)~\cite{CMS:2023boe}; as shown in the left panel of Fig.~\ref{fig:XYh}, the observed limit for $M_X=650$ GeV exceeds the expected one by more than $2\sigma$ for $m_Y\approx90$--100 GeV, while a smaller deviation is also visible for $M_X=600$ GeV. The $Y$ state would then match the 95 GeV diphoton excess.

-- CMS also reported, in the search for $X\to h(\to b\bar b)S(\to\gamma\gamma)$, a deviation at $(M_X,M_S)=(300,77)$ GeV with a local (global) significance of $3.3\sigma$ ($0.65\sigma$), while the same search shows an excess pointing to a state with a mass of about 150 GeV~\cite{ATLAS:2025XSH,Arcadi:2025excesses};

-- The ATLAS Run~II search in the $X\to S(\to b\bar b) H_{\rm SM} (\to\gamma\gamma)$ channel found its largest deviation at $(M_X,M_S)=(575,200)$ GeV, with a local (global) significance of $3.5\sigma$ ($2.0\sigma$), and did not confirm the CMS excess at 650 GeV~\cite{ATLAS:2025XSH}.

ATLAS has recently updated its search with 199 fb$^{-1}$ of data at 13 and 13.6 TeV, over the ranges $170\le M_X\le1000$ GeV and $15\le M_S\le500$ GeV~\cite{ATLAS:2025XSH}. No significant excess is observed, and the observed limits on $\sigma(X\to SH\to b\bar b\gamma\gamma)$ range from 9 fb to 0.06 fb, as shown in the right panel of Fig.~\ref{fig:XYh}. The situation is therefore not settled, and more data, in particular from Run~III, are needed. In the NMSSM, the 650 GeV excess can be interpreted as the doublet--like $H_3$ decaying into $H_1H_2$, with $H_1$ the 95 GeV state and $H_2$ the observed Higgs boson, as discussed below~\cite{Ellwanger:2023zjc}. As will be discussed later, in the 2HD+a model, the heavy states $H$, $A$ and $H^\pm$ with masses close to 650 GeV can produce the light pseudoscalar $a$ state in the cascades $A\to ah$, $H\to Za$ and $H^\pm\to W^\pm a$, the $a\to\gamma\gamma$ decay giving the diphoton signal accompanied by $b$ quarks, leptons or missing energy~\cite{Arcadi:2025excesses}. In the CP--violating MSSM, the cascades $H_{2,3}\to ZH_1$ and $H_{2,3}\to H_1H_1$, which are suppressed in the CP--conserving case, can play a similar role.

\underline{The NMSSM interpretation of the 95 and 650 GeV excesses}.

As discussed above, mild excesses of events, none of them significant, have been observed in the searches for additional Higgs bosons: at about 95--98 GeV in the $e^+e^-\to Zb\bar b$ channel at LEP and in the diphoton channel by CMS and ATLAS, and at about 650 GeV in the CMS search for a resonance decaying into the SM--like Higgs boson and a 95 GeV state in the $\gamma\gamma b\bar b$ final state. The NMSSM is a natural framework to interpret these excesses, with the singlet--like $H_1$ state at 95 GeV and the doublet--like $H_3$ state at 650 GeV, decaying into $H_1H_2$, $H_2$ being the SM--like Higgs boson~\cite{Ellwanger:2023zjc,Cao:2019ofo}. A recent analysis, including the latest constraints on the couplings of the SM--like Higgs boson, on additional Higgs bosons from the LHC and on dark matter direct detection, has shown that the excesses at 95 GeV in the diphoton channel and at 650 GeV in the $\gamma\gamma b\bar b$ channel can be fitted simultaneously at the $2\sigma$ level~\cite{Ellwanger:2023zjc}. 

This is illustrated in the left panel of Fig.~\ref{fig:NMSSM-cascades} and the lower right panel of Fig.~\ref{fig:XYh}, which shows the signal strengths of the 95 GeV state in the LEP $Zb\bar b$ channel (left) and in the LHC diphoton channel (right) for NMSSM points with $M_{H_3}\approx625$--645 GeV, the colored dots being benchmark points: the diphoton signal strength reaches about 0.17, within $1\sigma$ to $2\sigma$ of the measured value $\mu_{\gamma\gamma}\approx 0.24$, while the signal strength in the LEP channel remains below 0.03 in this configuration, i.e.\ well below the value of about 0.12 suggested by the LEP excess. Without the requirement of the 650 GeV state, the LEP and LHC excesses at 95 GeV can be described simultaneously by a singlet--like $H_1$ with a sizable doublet component, as discussed above.

\underline{Implications for the models}. 

For the CP--violating MSSM, the LHC results have closed the light $H_1$ regions of the CPX scenario: the observed Higgs boson must be the lightest, mostly CP--even state, with an exotic decay branching ratio of at most about 10\%, and the CP--violating effects can only be sizable in the heavy Higgs sector, as in the CPX4LHC scenarios discussed in \S\ref{sec:CPVMSSM}, where they could be revealed by the searches for the heavy states and by their cascade decays~\cite{Carena:2000ks}. For the NMSSM, the light singlet--like states remain viable, provided that their mixing with the observed Higgs boson is small and the decays $H_{\rm SM} \to A_1 A_1,H_1H_1$ have branching ratios below the present limits; the model can naturally accommodate the excesses at 95 GeV, in the LEP $b\bar b$ and the LHC $\gamma\gamma$ channels, and at 650 GeV in the $X\to Yh$ channel, with the specific prediction of the cascade $H_3\to H_1H_2$ and of the related signals in other final states. The HL--LHC, discussed in chapter~4, will test these possibilities.

\newpage
\section{Extended (non supersymmetric) Higgs sectors}
\label{chap:2}\label{chap:3}

The SM Higgs sector, with its single doublet of scalar fields, is the simplest possible realization of electroweak symmetry breaking, but there is no fundamental reason why it should be the one chosen by nature~\cite{Robens:2025BSM,Branco:2011iw,Ivanov:2017dad}. The fermion and gauge sectors of the SM are rich, with three generations of fermions and several gauge groups, and the Higgs sector could be equally rich. Extended Higgs sectors are predicted in many extensions of the SM that address some of its shortcomings, like supersymmetric theories which,as we have seen, need at least two Higgs doublets as we have seen in the previous section. Extensions of the Higgs sector are, however, strongly constrained. The $\rho$ parameter, which is automatically equal to one at tree level in models with only singlets and doublets scalar fields, eq.~(\ref{eq:rho}), restricts the possible representations, the absence of large flavor--changing neutral currents (FCNCs) restricts the possible couplings to SM fermions, and the measurements of the couplings of the observed Higgs boson discussed in chapter~1 imply that it should be very SM--like. Together with measurements in the electroweak and flavor sectors,  LHC data  constrain the additional Higgs states to be either heavy or very weakly coupled to SM particles. 

In this chapter, we review the simplest non--supersymmetric extensions of the Higgs sector\footnote{These have not been discussed in the earlier reviews \cite{Tome1,Tome2}, but an account has been given in the review of Ref.~\cite{DMreview} on dark matter through the Higgs portal, a discussion that we will complete and update here. This section, therefore, allows the author to fulfill a promise he made in the first tome of this review.}, the supersymmetric extensions having been discussed in the previous chapter. We first consider the extensions by a singlet scalar field, which can be CP--even, CP--odd, or both. We then discuss the two--Higgs doublet model (2HDM), the theoretical and indirect constraints on its parameters, the production and decay properties of its additional Higgs bosons, and the constraints from their direct searches at the LHC. We also consider the extensions of the 2HDM by an additional singlet field, either scalar or pseudoscalar or both;  these have been particularly interesting and recently studied as benchmarks for DM searches or to explain some excesses in LHC data. Finally, a few further extensions like three Higgs doublets, Higgs triplets and models with CP or flavor violation, as well as with the connection with dark matter, will be briefly commented up.  

In most if not all cases, and as in the previous chapter, the SM--like Higgs boson  with a mass of $M_h=125$ GeV will be denoted by $h$; $H$ will denote some  heavier CP-even state.

\subsection{Singlet extensions of the Higgs sector}
\label{sec:2.1}

The most straightforward extension of the SM Higgs sector consists in the introduction of a real scalar field which is singlet under the SM group~\cite{Silveira:1985rk,McDonald:1993ex,Burgess:2000yq,Robens:2015gla,Falkowski:2015iwa}. Such a field can mix with the SM Higgs field, leading to two CP--even Higgs states $h$ and $H$ that share the couplings of the SM Higgs to fermions and gauge bosons; this minimal extension is discussed in the first part of this chapter. In a second step, we consider the somewhat orthogonal scenario in which the new spin--0  state is a pseudoscalar which is very light and couples only to fermions while the effective couplings to gluons and photons are radiatively generated, the minimal axion-like model.  Finally, we consider the case in which a scalar and a pseudoscalar state are simultaneously present, which can be realized with a complex singlet field. Such resonances have been searched for in the diphoton and $t\bar t$ channels but a particularly interesting feature is that the pseudoscalar can be much lighter than the scalar, leading to exotic Higgs decays.

\clearpage
\subsubsection{A singlet scalar mixing with the SM Higgs}
\label{sec:2.1.1}

~~~~\underline{The theoretical set-up and the constraints on the model}

The simplest extension of the SM Higgs sector that one could think of  would be the addition of a scalar field $\phi$ that develops a vev and mixes with the 
SM--like Higgs doublet $\Phi$~\cite{Schabinger:2005ei,Patt:2006fw,OConnell:2006rsp,Barger:2007im,Profumo:2007wc,Baek:2011aa,Bertolini:2012gu,Robens:2015gla,Godunov:2015nea,Falkowski:2015iwa,Profumo:2014opa,Krnjaic:2015mbs,Winkler:2018qyg}. This scenario can be described through the following potential 
\begin{equation}
V(\Phi, \phi)= \lambda ( \Phi^\dagger \Phi)^2 + \mu^2 \Phi^\dagger \Phi+ 
{\lambda_{hH}} \Phi^\dagger \Phi {\phi}^2+{\lambda_\phi} {\phi}^4+\mu^2_\phi {\phi}^2,
\label{Vscalar2}
\end{equation}
in which $\Phi$ and $\phi$ represent, respectively, the SM Higgs doublet and the
new singlet field. Notice that the parameter with dimension of mass $\mu_\phi$
is such that $\mu^2_\phi  <0$ so that the field $\phi$ develops a non zero vev,
denoted $v_\phi$. The scalar potential would in general allow terms containing
an odd number of scalar fields but we have implicitly assumed the existence of a
$\mathbb{Z}_2$ symmetry forbidding these terms.  After electroweak symmetry
breaking, the real part of the field $\phi$, which is decomposed as
$\phi=(v_\phi+\eta)/\sqrt{2}$, mixes with the real part of the neutral component
of the SM doublet $\Phi$ giving the two mass eigenstates
\begin{eqnarray}
\label{eq:rotation}
\left( \begin{array}{c} h \\ H \end{array} \right)= \Re_\theta 
\left( \begin{array}{c} {\rm Re} (\Phi^0) \\ \eta \end{array} \right),
~~{\rm with}~~\Re_\theta \equiv  \left( \begin{array}{cc}
\cos\theta & \sin\theta \\ -\sin\theta & \cos\theta \end{array}
\right) . 
\end{eqnarray}
In the equation above, the mixing angle $\theta$ is defined in terms of the SM and new vevs, respectively, $v$ and $v_\phi$, by $\tan 2\theta={\lambda_{hH} v v_\phi}/({\lambda_\phi v_\phi^2-\lambda v})$ with 
$\frac{\pi}{8} \leq \pm \lambda_{hH}  \pm \frac{\pi}{8} \leq \frac{3\pi}{8}$. The two physical masses, are given by 
\bea
M_{H/h}^2 = (\lambda v + \lambda_\phi v_\phi) \pm |\lambda v^2 - \lambda_\phi 
v_\phi^2| \sqrt{1+ \tan^22\theta} \, .
\eea
As already mentioned, we identify the $h$ eigenstate with the SM--like Higgs boson; anticipating on this discussion, we will always assume $M_H> M_h$ in what follows. The phenomenology of the model can be thus described by three parameters in addition to the SM---like ones $v$ and $\lambda$: $\lambda_\phi, v_\phi,\,\lambda_{hH}$ or equivalently in terms of  $M_H,  \lambda_{hH}$ and $\sin\theta\equiv s_\theta$ using the  abbreviation $\Delta M^2 = M^2_H-M^2_h$
and the following relations \cite{Falkowski:2015iwa}
\bea
\label{eq:hSrelation}
\lambda = \frac{M^2_h}{2 v^2} + \frac{\Delta M^2 s^2_\theta}{2v^2},
\,\, \lambda_\phi = \frac{2\lambda^2_{hH} v^2}{s^2_{2\theta} \Delta M^2}
\left(\frac{M^2_H}{\Delta M^2}-s^2_\theta\right), \, \,  v_\phi = -  \frac{\Delta M^2s_{2\theta}}{2\lambda_{hH}v} . 
\eea
The Higgs mixing makes that the two mass eigenstates $h$ and $H$ will share the couplings of the SM Higgs to fermions and gauge bosons and the relevant Lagrangian can be written as
\bea
\mathcal{L}^{hH}_{\rm SM}=({h c_\theta - H s_\theta}) \big[{2 M_W^2} W^{+}_\mu W^{\mu -}+ {M_Z^2} Z^\mu Z_\mu-\sum_f {m_f} \bar f f \big]/ v \, . 
\eea
The trilinear Higgs couplings are slightly more complicated than in the SM, being
\begin{eqnarray}
\mathcal{L}_{\rm scal}^{hH} = -  \big[ \kappa_{hhh}~h^3+ \kappa_{hhH} s_\theta~h^2 H+ \kappa_{hHH} c_\theta ~h H^2 + \kappa_{HHH}~ H^3 \big] ({v}/{2}),
\end{eqnarray}
where the reduced couplings $\kappa_{hhh}, \kappa_{hhH}$ etc..., using $\lambda_{\rm red}= {\lambda_{hH}v^2}/{\Delta M^2}$,  are given by 
\bea
\kappa_{hhh}= ({M^2_h}/{v^2 c_\theta}) \left(c^4_\theta - s^2_\theta \lambda_{\rm red} \right), \,    \,
\kappa_{hhH}= ({2M_h^2+M_H^2}) \, \left ( c^2_\theta+  \lambda_{\rm red} \right)/{v^2} , \nonumber \\
\kappa_{HHH}= ({M^2_h}/{v^2 s_\theta}) \left(s^4_\theta + c^2_\theta \lambda_{\rm red}  \right), \,    \,
\kappa_{HHh}= ({2M_h^2+M_H^2}) \, \left ( s^2_\theta+ \lambda_{\rm red} \right)/{v^2}. 
\eea
The parameters $\sin\theta, M_H$ and $\lambda_{hH}$, or equivalently $\lambda_\phi, v_\phi,\,\lambda_{hH}$,   are subject to experimental and theoretical constraints that we now summarize. 

 First, a combination of the two Higgs states needs to satisfy the constraints that usually apply for a SM- 
 like heavy Higgs boson, namely from the unitarity in the scattering amplitudes of massive gauge bosons at high--energy  and from electroweak precision observables, i.e. the contributions  to the $\rho$ parameter. Naively, one should have \cite{Englert:2011yb}: 
\bea
M_H^2 s^2_\theta + M_h^2 c^2_\theta \lsim 4\sqrt 2 \pi/3 G_F \approx (700~{\rm GeV})^2 , 
\eea
from perturbative~unitarity and, from the electroweak precision observables or  
$\Delta \rho$: 
\bea
\log M_H^2 s^2_\theta + \log M_h^2 c^2_\theta \lsim \log (v/\sqrt 2)^2 = \log (175~{\rm GeV})^ 2 \, .
\eea
But in fact, the constraints from the requirement that the three couplings of the scalar potential, namely $\lambda, \lambda_\phi$ and  $\lambda_{hH}$, remain perturbative up to the Planck scale are much stronger.  There are also constraints from the requirement of the stability of the electroweak vacuum as well as a positive Higgs mass spectrum and, actually, one needs   $4 \lambda \lambda_\phi > \lambda^2_{hH}$ to have $M_h,M_H>0$ and $\lambda \lambda_\phi >0$ for the scalar potential to be  bounded from below. These constraints can be determined by the renormalization group evolution of the quartic couplings $\lambda,\lambda_{hH},\lambda_\phi$ and have been  discussed e.g. in Refs.~\cite{Falkowski:2015iwa,EliasMiro:2012ay}.  

\noindent \underline{Higgs decays and production at the LHC} 

We discuss now the possible constraints from the LHC data on the SM--like Higgs boson~\cite{Robens:2015gla,Robens:2016xkb,Falkowski:2015iwa}. Indeed, Higgs mixing will make that the couplings of the observed 125 GeV $h$ boson to fermions and gauge bosons, compared to those expected in the SM,  will be multiplied by $\cos\theta$ and those of $H$ multiplied by $\sin\theta$. This results into $h$ production cross sections and decay branching ratios of
\bea
\begin{array}{c}
\sigma(h) = \cos^2 \theta \times \sigma(H_{\rm SM}) \\
{\rm BR} (h \! \to \! XX) \! =\!  {\rm BR} ( H_{\rm SM} \! \to \! XX) 
\end{array} \ \bigg\} \ 
\Rightarrow  \mu_{XX} = \cos^2 \theta \times \mu_{XX}|_{\rm SM}\; .
\eea
As a matter of fact, while the cross sections are suppressed by mixing, the
decay branching  ratios are not, as the factor $\cos\theta$ drops out in the
ratio of partial to total decay widths. The signal strength is hence only
suppressed by $\cos^2\theta$ compared to the SM expectation. Using the combined
total signal strengths of the 125 GeV Higgs as determined at Run~II by ATLAS and CMS with all production and decay channels and  given in eq.~(\ref{eq:muincl}), on gets
\beq 
\mu_{\rm tot}\lsim 0.9~{\rm at}~95\%{\rm CL}\Rightarrow \sin^2\theta \lsim 0.1 \, . 
\eeq
When imposing the constraints on the couplings in the scalar potential $\lambda, \lambda_\phi, \lambda_{hH}$, which can be turned into constraints on the $H$ mass, this implies that one should have $M_H \gsim 200\,(400)$ GeV for $|\lambda_{hH}|\! \simeq\! 0.1 \,(0.25)$, which justifies  our initial choice $M_H > M_h=125$ GeV. 

We now turn to the production rates and the decay branching ratios of the $H$ state which, once the
mass $M_H$ and the mixing angle $\theta$ are known, are almost completely fixed.  If $M_H$ is close to 125 GeV, the $H$ decay modes are similar to that of the observed  $h$ boson discussed in \S1.1.2 if there are no invisible decays. The main standard decays will be thus $b\bar{b}$ followed by the decays into $c\bar{c}$, $\tau^+\tau^-$ and $gg$ with branching ratios of the order of a few percent; the $\gamma\gamma$ and $Z \gamma$ loop decay modes have small rates, a few per mille. The $H$ state will also decay into $WW$ and $ZZ$ pairs, one of the gauge bosons being virtual. The former has a significant  branching ratio  starting from $M_H \gsim 140$ GeV and becomes the dominant mode; in fact, in the mass range $M_H=160$--180 GeV, it is the only relevant decay. Above $M_H \approx 180$ GeV, the $H$ state will mainly decay into real vector bosons, with fractions of  $\frac23$ for $WW$ and  $\frac13$  for $ZZ$ decays sufficiently above the thresholds. The opening of the $t\bar{t}$ decay channel for $M_H\gsim 350$ GeV does not alter  this pattern much as the branching ratio for this decay does not exceed the value of $\approx 20\%$  reached at $M_H \approx 400$ GeV and decreases with $M_H$. 

\begin{figure}[!h]
\vspace*{-3cm}
\centerline{ \includegraphics[scale=0.83]{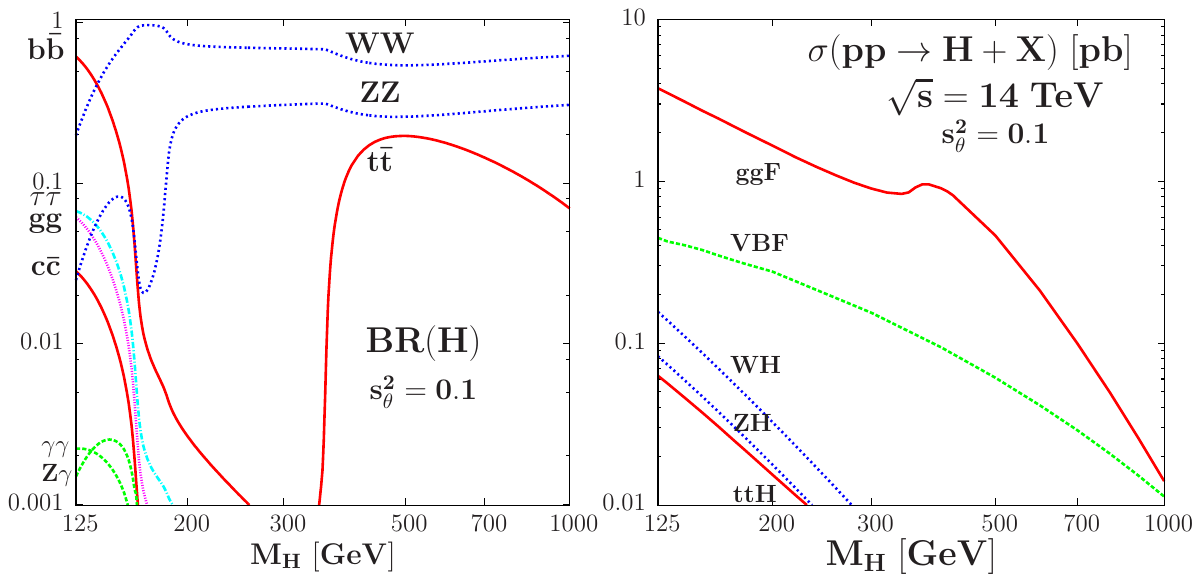} }
\vspace*{-13.5cm}
\caption{The decay branching fractions obtained {\tt HDECAY} 
\cite{Djouadi:1997yw,Djouadi:2006bz,Djouadi:2018xqq} (left) and the cross sections at the LHC in the main channels obtained with the programs of Ref.~\cite{Michael-web} (right) for a heavy CP--even $H$ state  
as a function of its mass and for a mixing angle $\sin^2\theta=0.1$.} 
\label{Fig:Hmixrates}
\vspace*{-2mm}
\end{figure}

The branching ratios are summarized in Fig.~\ref{Fig:Hmixrates} (left) as a function of $M_H$.  If
$M_H \lsim 180$ GeV, the $H$ state is very narrow with a total width of $\Gamma_H \lsim 100$ MeV for $\sin^2\theta=0.1$ for instance, but the width rapidly increases. However, for the same mixing angle and $M_H=1$ TeV, it reaches  $\Gamma_H \approx 50$ GeV  and, thus, much less than for the  SM--like Higgs.  

For the single production of the $H$ state at the LHC, the mechanisms
are again the same as for the SM--like Higgs discussed in \S 1.1.3~\cite{YR4,Robens:2016xkb}.  There is first the $gg \to
H$ process which mainly proceeds through top quark loops and is always dominant,  vector  
boson fusion $qq \to Hqq$ which has a one order of magnitude smaller rate than 
gluon--fusion for $M_H \lsim 500$ GeV but becomes comparable  for $M_H \approx 1$ TeV,  and then come the Higgs strahlung processes $q\bar q\to VH$ with $V=W,Z$
and the associated production with top quark pairs $pp \to t\bar t H$ which have
reasonable production rates only for $M_H \lsim 200$--300 GeV for  $\sin^2\theta
\lsim 0.1$.  

The total cross sections at the LHC at $\sqrt s\!=\!14$ TeV,  including some higher order corrections, are displayed in Fig.~\ref{Fig:Hmixrates} (right) as a function of $M_H$ and for $\sin^2\theta\!=\!0.1$. At low $M_H$, they are one order of magnitude smaller than for the SM-like Higgs and they  become increasingly smaller for a heavier $H$. Nevertheless, for not too small mixing,  they are  substantial
enough for the direct searches conducted at the LHC to be rather effective.

\underline{Direct searches of the heavier Higgs at the LHC}

\begin{figure}[!h]
\vspace*{-1mm}
\centerline{\hspace*{-2mm}
\includegraphics[scale=0.45]{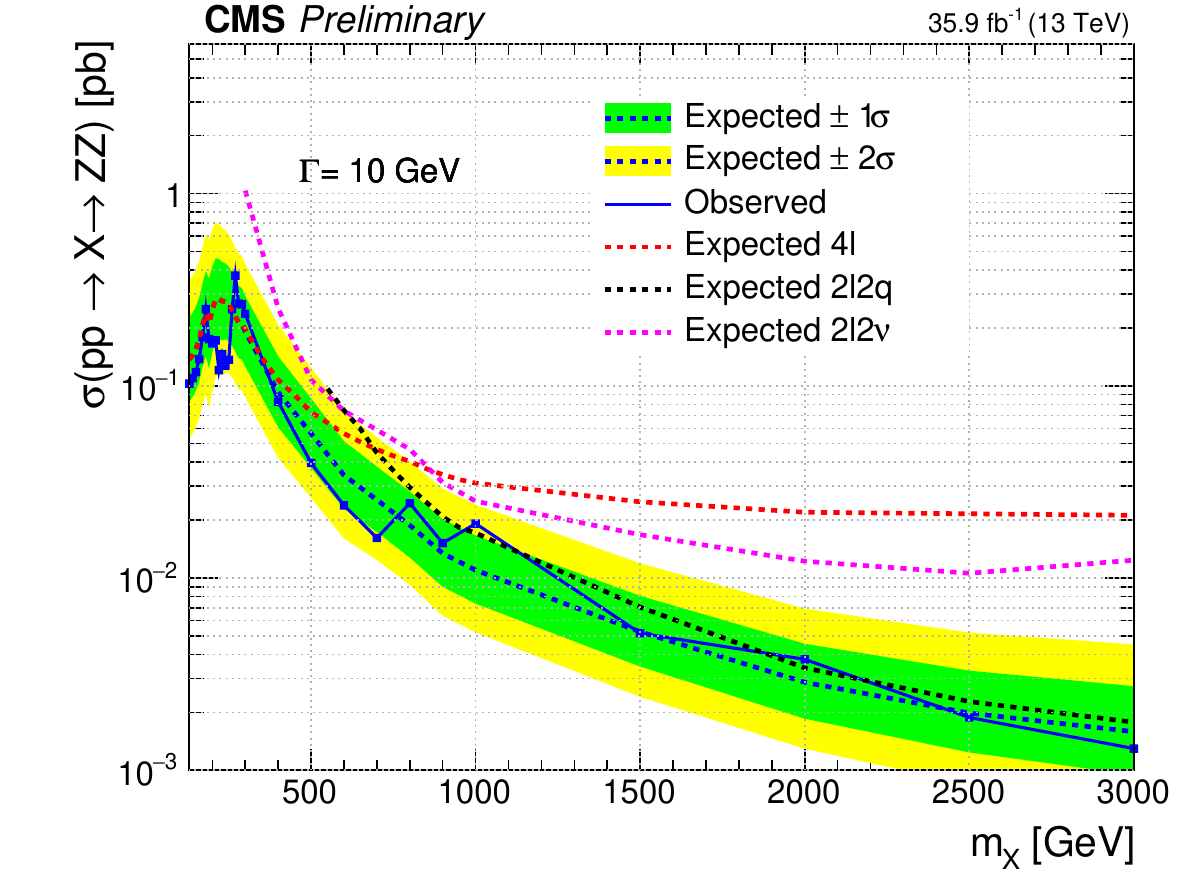}\hspace*{-4mm} 
            \includegraphics[scale=0.45]{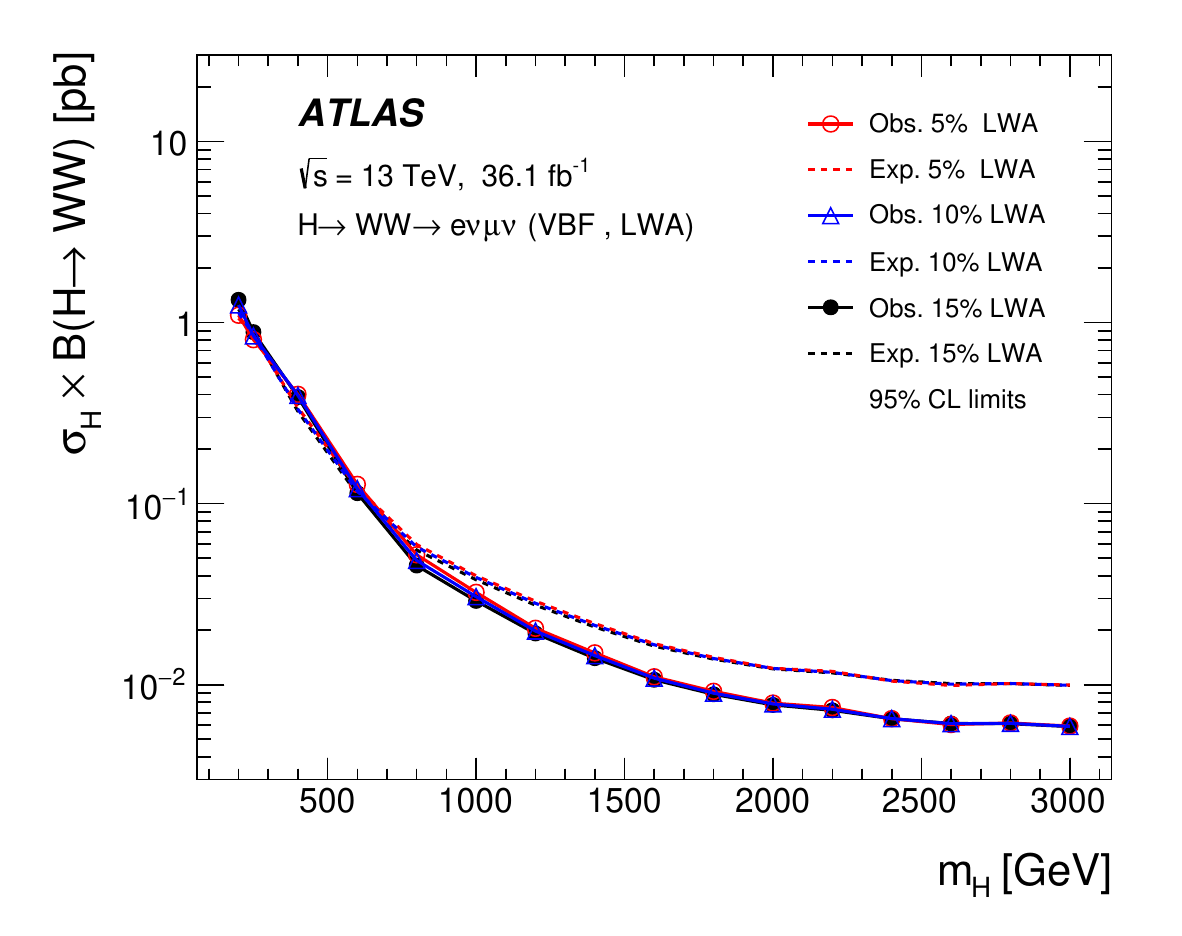} } 
\vspace*{-.1cm}
\caption{Expected and observed upper 95\%CL limits on the cross section times 
branching ratio as a function of the mass from two searches of a heavy Higgs boson at $\sqrt s=13$ TeV with about 36 fb$^{-1}$. Left: a CMS analysis in the  channel $pp\to H\to ZZ \to 4\ell, 2\ell 2q, 2\ell 2\nu$ separately and their combination for a width $\Gamma_H= 10$ GeV \cite{Sirunyan:2018qlb}. Right: an ATLAS analysis in the channel $gg\to H \to WW \to e\nu \mu \nu$ for a 
width of 5, 10 and 15\% of the Higgs mass \cite{Aaboud:2017gsl}.}
\label{Fig:pp-Hmix-VV}
\vspace*{-1mm}
\end{figure}

The searches of a scalar singlet $H$ at the LHC follow that of a heavy but SM-like Higgs state discussed in \S 1.3. The most promising  channels for $M_H \! \gsim \!  200$ GeV are $gg \!\to \! H$ and $qq \! \to \! qqH$ with $H \! \to \! WW$ and $H \! \to \! ZZ$ since  these decays are by far dominant if not exclusive. In Fig.~\ref{Fig:pp-Hmix-VV}, shown are the expected and observed 95\%CL upper limits of the production cross section times the branching ratio as a
function of $M_H$ in these two channels.  The left panel shows a CMS analysis at
$\sqrt s \! =\! 13$ TeV and 36 fb$^{-1}$ data of the  $H\to \! ZZ \! \to \! 4\ell, 2\ell 2q, 
2\ell 2\nu$ final states and their combination when the $H$ boson is produced
in  gluon-fusion and VBF (with a small contribution of $HV$) processes and has a total
width of 10 GeV \cite{Sirunyan:2018qlb}. Cross sections at the 0.1 pb level are
excluded at low masses, meaning that $\sin^2\theta$ values smaller than 0.1 and
even 0.01 are excluded for $M_H \lsim 500$ GeV,  and the limit extends to 1 fb
at masses of 3 TeV.  In the right panel of Fig.~\ref{Fig:pp-Hmix-VV}, shown is a
similar analysis performed by ATLAS \cite{Aaboud:2017gsl}  and
with a similar data sample but for the  process $qq \to qqH$ with $H \to WW \to
e\nu \mu \nu$. Here, the total Higgs width has been chosen to be 5, 10 and 15\%
of the Higgs mass. Once all leptonic channels have been added and when gluon-fusion is also included, the exclusion limits become comparable to those
derived in the $H\to ZZ$ mode.  

\begin{figure}[!h]
\hspace*{-.2cm}
\centerline{\includegraphics[scale=0.44]{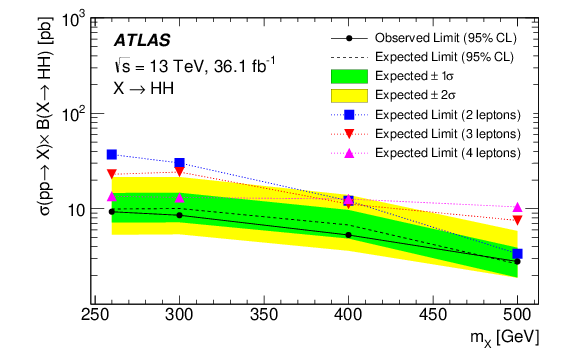}\hspace*{-2mm}
            \includegraphics[scale=0.44]{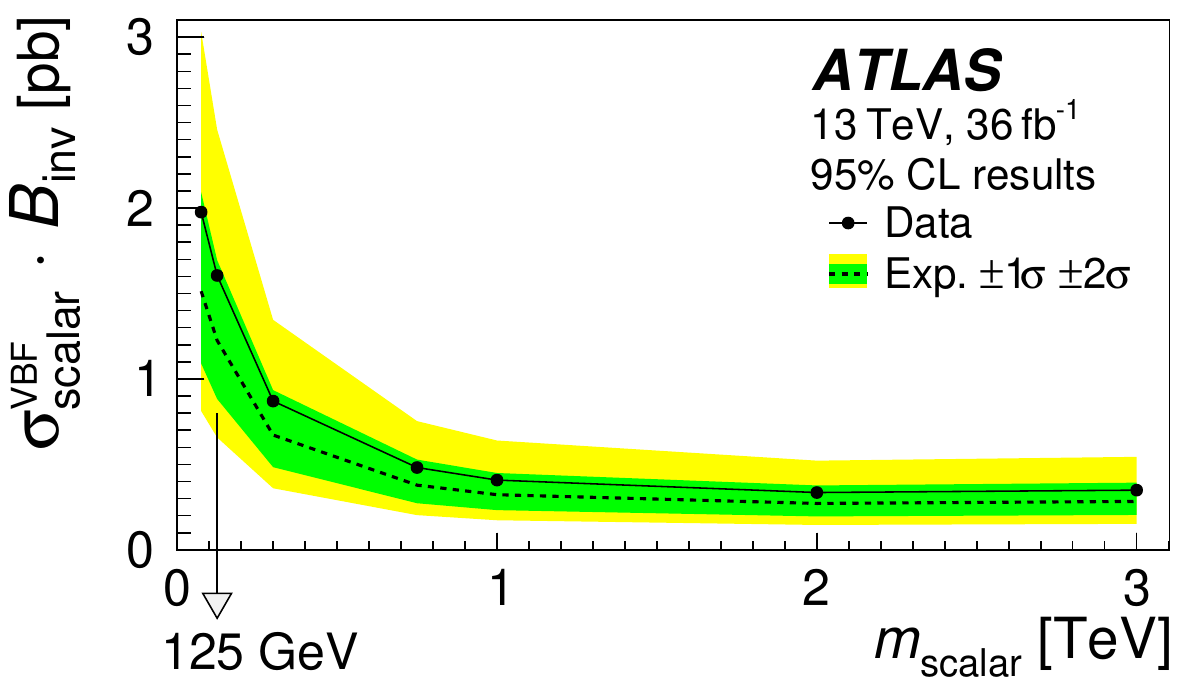} }
\vspace*{-.1cm}
\caption{Expected and observed 95\%CL exclusion limits on the product of the cross section and branching fraction as a function of the mass in two channels. Left: a CMS search at $\sqrt s=8$ and 13 TeV for the final state $H \to \gamma\gamma$ in the low mass range \cite{Sirunyan:2018aui}. Right:  The 95\%CL limit on the VBF cross section times the branching fraction to invisible decays of a heavy mixed Higgs boson as a function of its  mass from an ATLAS analysis at $\sqrt s=13$ TeV and 36 fb$^{-1}$ data; from   Ref.~\cite{Aaboud:2018sfi}.}
\label{Fig:pp-Hmix-others}
\vspace*{-2mm}
\end{figure}

A channel that does not occur in the SM is the  resonant $pp\to H \to hh$ mode. The decay width depends on the coupling $g_{Hhh}$ which can be sizable, and grows with $M_H$ while those of the decays into $WW,ZZ$ bosons grow like $M_H^3$, are thus far larger at high $M_H$. The mode $H\to hh$ can thus be important only for masses $M_H \lsim 500$ GeV. A search in the topology $pp \!\to \! H\to \! hh \! \to \! 2W2W^*\! \to$ leptons has been performed by ATLAS at Run~II with 36 fb$^{-1}$ data 
\cite{Aaboud:2018ksn} and the results, for $\sigma(pp \! \to \! H) \! \times {\rm
BR}(H\! \to \! hh)$ as a function of $M_H$ in the range 260--500 GeV, are shown in the
left--hand side of Fig.~\ref{Fig:pp-Hmix-others}. The individual limits in the
$2\ell$, $3\ell$ and $4\ell$  topologies and their combination are given. No excess
was found and a combined observed 95\%CL limit of  about 10 fb to 3 fb has
been set on the production times decay rate  for the two extreme Higgs mass
values, respectively 260 and 500 GeV. This corresponds to an observed 95\%CL
upper limit of 160 times the SM rate for non--resonant $hh$ production. 

In the case where invisible $H$ decays are present, direct searches have been performed
at the LHC in various channels. In Fig.~\ref{Fig:pp-Hmix-others} (right) we display an example of a VBF search performed by ATLAS at $\sqrt s=13$ and 36 fb$^{-1}$ data. The 95\%CL
exclusion limits on $\sigma (qq \to qqH)$ times the invisible BR($H \to XX)$ is shown as a function of $M_H$. As can be seen, it ranges from 1~pb  at $M_H=300$ GeV to 0.3 pb at $M_H=1$--3 TeV and, when confronted with Fig.~\ref{Fig:Hmixrates} of the total cross sections including VBF for $\sin^2\theta=0.1$, one sees that the search is not yet constraining for values of the mixing angle allowed by indirect constraints.  Similar results were obtained in a CMS analysis using Run~I data \cite{CMS:2014inv}.

\subsubsection{A singlet pseudoscalar: axion--like particles}
\label{sec:2.1.2}

~~~~\underline{Motivations and effective Lagrangian}. 

A light pseudoscalar singlet $a$ is naturally obtained as the pseudo--Nambu--Goldstone boson of a global U(1) symmetry that is spontaneously broken at a scale $f$ well above the electroweak scale, and explicitly broken by a small amount. The QCD axion, which solves the strong CP problem, is the best known example, but such axion--like particles (ALPs) appear in many extensions of the SM, with masses and couplings that are not related as for the QCD axion. Because of the approximate shift symmetry $a\to a+{\rm const}$, the ALP mass is protected and its couplings to SM particles are suppressed by the scale $\Lambda\sim f$, the ALP interacting only through derivatives or through the anomalous couplings to gauge fields. The most general effective Lagrangian, including operators up to dimension five, reads~\cite{Georgi:1986df,Bauer:2017ALP}
\beq
{\cal L}_{\rm eff} \ni \frac{\partial^\mu a}{2\Lambda} \sum_f c_{ff}\,\bar f\gamma_\mu\gamma_5 f + g_s^2\,C_{GG}\,\frac{a}{\Lambda}\,G_{\mu\nu}^A\tilde G^{\mu\nu,A} + g_2^2\,C_{WW}\,\frac{a}{\Lambda}\,W_{\mu\nu}^A\tilde W^{\mu\nu,A} + g_1^2\,C_{BB}\,\frac{a}{\Lambda}\,B_{\mu\nu}\tilde B^{\mu\nu} \,,
\label{eq:ALP-Leff}
\eeq
where the ALP kinetic term and its mass $M_a$, which results from a small explicit breaking of the shift symmetry, are not written, and $\tilde X^{\mu\nu}=\frac12\epsilon^{\mu\nu\alpha\beta}X_{\alpha\beta}$. In general, the ALP couples through the derivative to the currents of all the chiral fermion multiplets of the SM, with hermitian coupling matrices in generation space; we have kept here only the flavor--diagonal couplings, which combine into the axial--vector currents with coefficients $c_{ff}$, the vector currents being conserved and not contributing~\cite{Bauer:2017ALP}. After EWSB, the couplings to the electroweak gauge bosons can be written in terms of the photon and $Z$ boson fields as
\beq
{\cal L}_{\rm eff}^{D\le 5} \ni e^2\,C_{\gamma\gamma}\,\frac{a}{\Lambda}\,F_{\mu\nu}\,\tilde F^{\mu\nu} + \frac{2e^2}{s_W c_W}\,C_{\gamma Z}\,\frac{a}{\Lambda}\,F_{\mu\nu}\,\tilde Z^{\mu\nu} + \frac{e^2}{s_W^2 c_W^2}\,C_{ZZ}\,\frac{a}{\Lambda}\,Z_{\mu\nu}\,\tilde Z^{\mu\nu} \,,
\label{eq:ALP-gaZ}
\eeq
with
\beq
C_{\gamma\gamma} = C_{WW} + C_{BB} \,, \qquad C_{\gamma Z} = c_W^2\,C_{WW} - s_W^2\,C_{BB}\,, \qquad C_{ZZ} = c_W^4\,C_{WW} + s_W^4\,C_{BB}\,.
\label{eq:ALP-Cgg}
\eeq
The couplings to the Higgs doublet $\Phi$, which are relevant for the exotic decays of the observed Higgs boson, first appear at dimension six or seven~\cite{Bauer:2017ALP},
\beq
{\cal L}_{\rm eff}^{D\ge 6} = \frac{C_{ah}}{\Lambda^2} \left( \partial_\mu a\right)\!\left( \partial^\mu a\right) \Phi^\dagger\Phi + \frac{C_{ah}'}{\Lambda^2}\,m_{a,0}^2\,a^2\Phi^\dagger\Phi + \frac{C_{Zh}^{(7)}}{\Lambda^3} \left( \partial^\mu a\right) \left( \Phi^\dagger\,iD_\mu\,\Phi + \mbox{h.c.} \right) \Phi^\dagger\Phi + \dots \,,
\label{eq:ALP-Higgs}
\eeq
the first two operators inducing the decay $h\to aa$ and the last one the decay $h\to Za$; in extensions of the SM with new heavy particles that acquire their mass from EWSB, the $haZ$ coupling can also be generated at dimension five through a non--polynomial operator, so that the two decays are characterized by effective coefficients $C_{ah}^{\rm eff}$ and $C_{Zh}^{\rm eff}$~\cite{Bauer:2017ALP}.

The derivative couplings to fermions may look very different from the Yukawa--type coupling $a\bar f i\gamma_5 f$ of a usual pseudoscalar Higgs boson, such as the $A$ state of the 2HDM. They are, however, equivalent for most processes. Integrating by parts and using the equations of motion of the fermions, one finds for a flavor--diagonal coupling $c_{ff}$~\cite{Bauer:2018uxu}
\beq
\frac{c_{ff}}{2}\,\frac{\partial^\mu a}{\Lambda}\,\bar f\gamma_\mu\gamma_5 f = - c_{ff}\,\frac{m_f}{\Lambda}\,a\,\bar f\,i\gamma_5 f + c_{ff}\,\frac{N_c^f Q_f^2}{16\pi^2}\,\frac{a}{\Lambda}\,e^2 F_{\mu\nu}\,\tilde F^{\mu\nu} + \dots \,,
\label{eq:ALP-equiv}
\eeq
where the second term is generated by the axial anomaly and the dots denote similar terms for the other gauge fields. For processes involving a single ALP, the derivative coupling is thus equivalent to a pseudoscalar Yukawa coupling proportional to the fermion mass, $g_{aff}=c_{ff}m_f/\Lambda$, i.e.\ to the coupling of a CP--odd Higgs boson with $v$ replaced by $\Lambda/c_{ff}$, the anomaly terms only shifting the couplings to the gauge bosons~\cite{Georgi:1986df}. The two descriptions differ only in processes involving two ALPs or non--conserved chiral currents, for instance in loops involving $W$ bosons or in flavor--changing transitions~\cite{Bauer:2020jbp}. An ALP is thus a light pseudoscalar Higgs--like state with couplings suppressed by the large scale $\Lambda$, the main difference with the CP--odd Higgs bosons of extended Higgs sectors being the origin of its lightness and the strength of its couplings. For a recent review of the ALP effective theory and its collider signatures, see also Ref.~\cite{Brivio:2017ije}.

\underline{Constraints from non--LHC data and from the Higgs signal strengths}.

Let us first discuss the decays of the axion-like particle. The decay rates of the ALP into photons, charged leptons and gluons are given by~\cite{Bauer:2017ALP,Bauer:2018uxu}
\bea
\Gamma(a\to\gamma\gamma) &=& \frac{4\pi\alpha^2 M_a^3}{\Lambda^2}\,\big| C_{\gamma\gamma}^{\rm eff} \big|^2 \,, \nonumber \\
\Gamma(a\to f\bar f) &=& N_c^f\,\frac{M_a m_f^2}{8\pi\Lambda^2} \left| c_{ff}^{\rm eff}\right|^2\sqrt{1-\frac{4m_f^2}{M_a^2}}\, , \nonumber \\
\Gamma(a\to gg) &=& \frac{32\pi\,\alpha_s^2(M_a)\,M_a^3}{\Lambda^2} \left[ 1 + \frac{83}{4}\,\frac{\alpha_s(M_a)}{\pi} \right] \left| C_{GG}^{\rm eff} \right|^2\,,
\label{eq:ALP-decays}
\eea
with $N_c^f=1\,(3)$ for leptons (quarks). The decays into quarks, dominantly $a\to c\bar c$ and $b\bar b$ when kinematically allowed, and the decay into gluons are described by these perturbative expressions only for $M_a$ well above the QCD scale, where the QCD corrections can be included, as for the CP--odd Higgs bosons, through running quark masses; at lower masses, the ALP decays into hadrons such as $3\pi$. The effective coefficients $C_{\gamma\gamma}^{\rm eff}$ and $C_{GG}^{\rm eff}$ include, besides the tree--level couplings of eq.~(\ref{eq:ALP-Cgg}), the contributions of the fermion loops induced by the couplings $c_{ff}$; as a result of the equivalence of eq.~(\ref{eq:ALP-equiv}), these are given by the same pseudoscalar form factor $A^A_{1/2}(\tau_f)$ that appears in the loop--induced $A\to\gamma\gamma$ and $gg\to A$ amplitudes of CP--odd Higgs bosons, eq.~(\ref{eq:formfactors}). Similarly, $c_{ff}^{\rm eff}$ includes the loop corrections induced by the gauge boson couplings. Depending on the relative size of the coefficients and on $M_a$, the ALP can thus decay dominantly into photons, which is natural for $M_a<2m_e$ or when the couplings to fermions are suppressed, into lepton pairs, or into hadrons; for a light ALP with small couplings, its decay length can be macroscopic, leading to displaced vertices or missing energy at colliders.

\begin{figure}[!h]
\hspace*{-3mm}
\centering
\begin{minipage}[c]{0.48\textwidth}\centering\includegraphics[width=\textwidth]{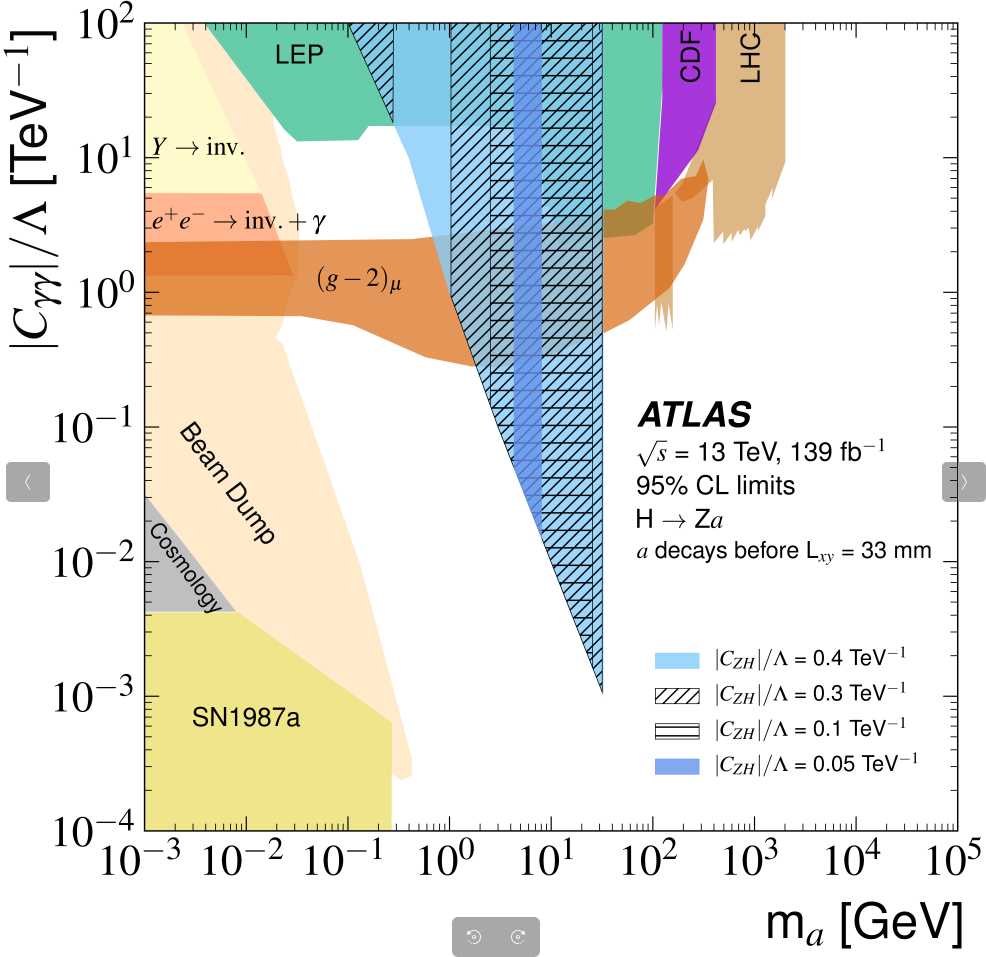
}\end{minipage}\hspace*{2mm}
\begin{minipage}[c]{0.46\textwidth}\centering\includegraphics[width=\textwidth]{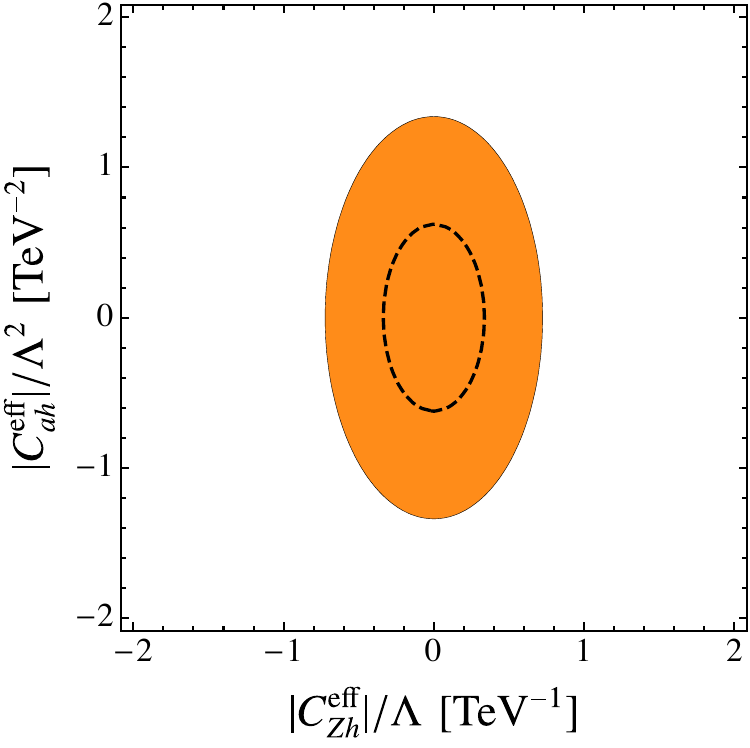}\end{minipage}
\vspace*{-.2mm}
\caption{Left: ATLAS observed 95\%CL exclusion contours from the search for $h\to Za$, $a\to\gamma\gamma$ in the plane of the ALP mass and its coupling to photons, $|C_{\gamma\gamma}|/\Lambda$, for different values of $|C_{Zh}^{\rm eff}|/\Lambda$, compared with the constraints from LEP, beam--dump experiments, $(g-2)_\mu$, astrophysics and cosmology; the ALP is assumed to decay within 33 mm of the interaction point~\cite{ATLAS:2023HZa}. Right: region of the $[C_{Zh}^{\rm eff},C_{ah}^{\rm eff}]$ plane allowed by the bound ${\rm BR}(h\to{\rm BSM})<0.34$ from the global analysis of the Higgs couplings (orange), with the Run II bound for ${\rm BR}(h\to{\rm BSM})<0.1$ at the HL--LHC (dashed line)~\cite{Bauer:2017ALP}.}
\label{fig:ALP-constraints}
\vspace*{-2mm}
\end{figure}

 The ALP couplings are constrained by a wealth of data from particle physics, astrophysics and cosmology, which are summarized for instance in Refs.~\cite{Bauer:2017ALP,Bauer:2018uxu} and, for the ALP--photon coupling in the mass range relevant here, in the left panel of Fig.~\ref{fig:ALP-constraints}. Very light ALPs, $M_a\lsim$ 1 MeV, are probed by laboratory experiments (light--shining--through--walls, helioscopes such as CAST) and by astrophysics (horizontal branch stars, supernova SN1987a), which exclude couplings much below the TeV$^{-1}$ level, while cosmology constrains long--lived ALPs. In the MeV to GeV range, beam--dump experiments are sensitive to ALPs with decay lengths of the order of the dump size. Above the GeV, the constraints come from colliders: at LEP, the processes $e^+e^-\to\gamma a\to3\gamma$ and $e^+e^-\to\gamma+{\rm invisible}$ and, most importantly, the decays $Z\to\gamma a$ with a rate~\cite{Bauer:2018uxu}
\beq
\Gamma(Z\to \gamma a)=\frac{8\pi\alpha\,\alpha(M_Z)\,M_Z^3}{3s_W^2 c_W^2\Lambda^2}\,\big| C_{\gamma Z}^{\rm eff} \big|^2 \left( 1 - \frac{M_a^2}{M_Z^2} \right)^3,
\label{eq:Z-ga}
\eeq
followed by $a\to\gamma\gamma$ or by an invisible ALP, as searched for at LEP and in $Z\to3\gamma$ at the LHC; these constrain the couplings $C_{\gamma\gamma}$ and $C_{\gamma Z}$ to be below the TeV$^{-1}$ level for ALP masses up to the $Z$ mass; see Fig.~\ref{fig:ALP-constraints} (right). At the LHC, the production in association with photons and in photon fusion, as well as the light--by--light scattering in heavy--ion collisions discussed below, extend these limits to higher masses.

The couplings $C_{ah}^{\rm eff}$ and $C_{Zh}^{\rm eff}$ to the Higgs boson are constrained independently of the ALP decay modes by the measured signal strengths of the observed Higgs boson, which limit the branching ratio of its decays into beyond the SM (BSM) final states, as discussed in chapter~1. The decay rates into $Za$ and $aa$ are given by~\cite{Bauer:2017ALP,Bauer:2018uxu}
\bea
\Gamma(h \to Za)&=&\frac{M_h^3}{16\pi\,\Lambda^2}|C_{Zh}^{\rm eff}|^2\lambda^{3/2}\Big(\frac{M_Z^2}{M_h^2},\frac{M_a^2}{M_h^2}\Big)\,, \nonumber \\
\Gamma(h \to aa)&=&\frac{M_h^3\,v^2}{32\pi\,\Lambda^4}|C_{ah}^{\rm eff}|^2\left(1-\frac{2M_a^2}{M_h^2}\right)^2\sqrt{1-\frac{4M_a^2}{M_h^2}}\,,
\label{eq:h-Za-aa}
\eea
with $\lambda(x,y)=(1-x-y)^2-4xy$. Because of the small width of the Higgs boson, these decays can have large branching ratios even for a new physics scale $\Lambda$ of a few TeV. The region of the $[C_{Zh}^{\rm eff},C_{ah}^{\rm eff}]$ plane allowed by the bound ${\rm BR}(h\to{\rm BSM})<0.34$ from the Run~I global analysis of the Higgs couplings is shown in the right panel of Fig.~\ref{fig:ALP-constraints}: it corresponds to $|C_{Zh}^{\rm eff}|/\Lambda$ and $|C_{ah}^{\rm eff}|/\Lambda^2$ of order 1 TeV$^{-1}$ and 1 TeV$^{-2}$, respectively, while the now present bound ${\rm BR}(h\to{\rm BSM})<0.1$ (dashed line) reduces these values by about a factor of two~\cite{Bauer:2017ALP}.

\underline{ALP searches at the LHC}. 

At the LHC, besides the exotic $h \to aZ$ and $h \to aa$ decays above which probe the couplings $C_{Zh}^{\rm eff}$ and $C_{ah}^{\rm eff}$, ALPs can be produced in gluon fusion through the $C_{GG}$ coupling, in association with photons or $Z$ bosons through $C_{\gamma\gamma}$ and $C_{\gamma Z}$, in photon fusion, in particular in ultraperipheral heavy--ion collisions. Concerning the collider constraints on the ALP--photon coupling~\cite{Bauer:2018uxu}, besides the LEP and CDF limits, the LHC searches for $pp\to\gamma a\to3\gamma$ and for $Z\to\gamma a$ cover ALP masses up to the TeV scale, and the light--by--light scattering in photon fusion, $\gamma\gamma\to a\to\gamma\gamma$, provides the strongest limits for masses between a few GeV and about 100 GeV~\cite{Bauer:2018uxu}. In heavy--ion collisions, the photon flux is enhanced by the factor $Z^4$, and the ATLAS measurement of light--by--light scattering in ultraperipheral Pb--Pb collisions sets limits that improve on those from proton collisions for $M_a$ between about 5 and 100 GeV~\cite{Knapen:2017ebd}. The exotic Higgs decays complete this picture, as discussed below.

\begin{figure}[!h]
\vspace*{-1mm}
\centering
\begin{minipage}[c]{0.52\textwidth}\centering\includegraphics[width=\textwidth]{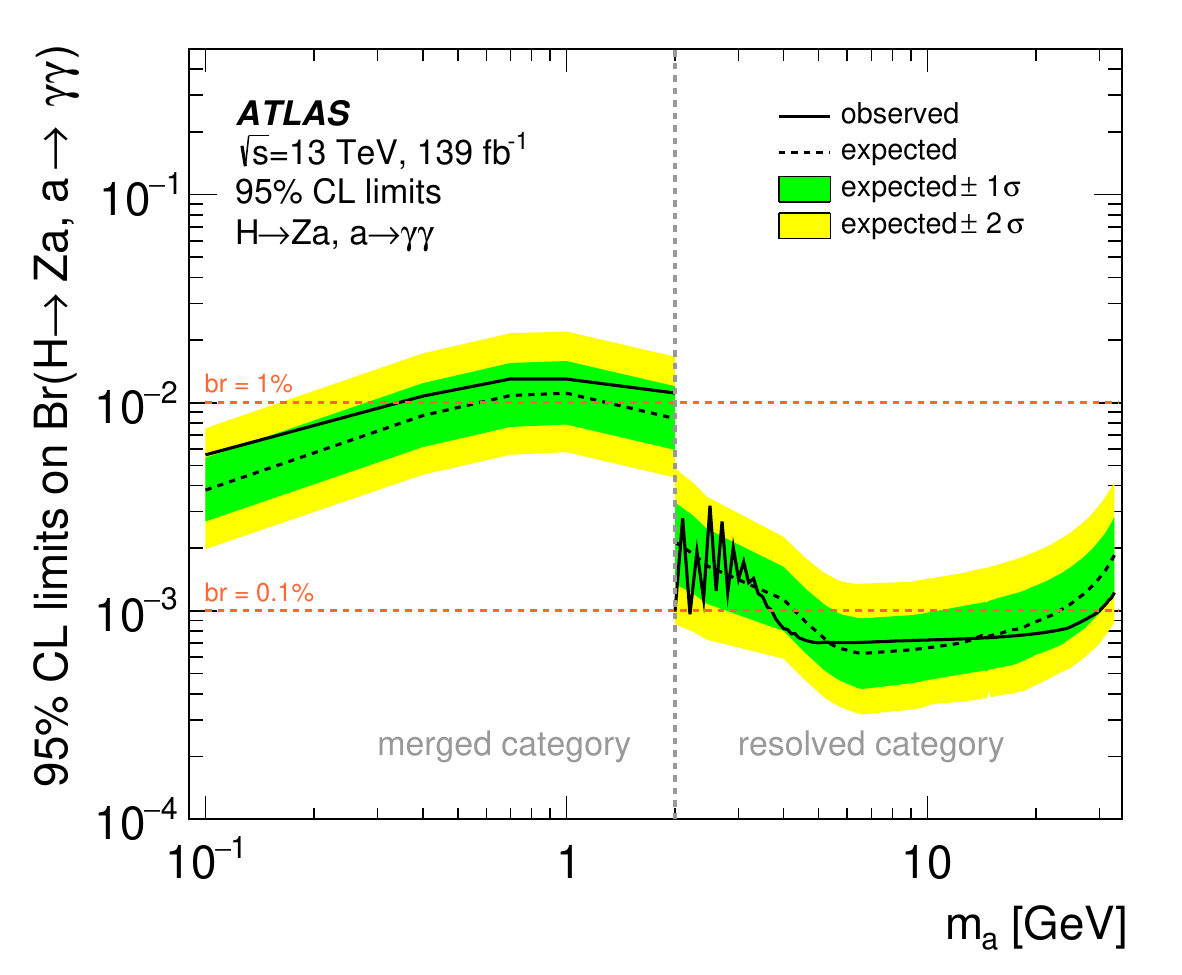}\end{minipage}\hspace*{-3mm}
\begin{minipage}[c]{0.49\textwidth}\centering\includegraphics[width=\textwidth]{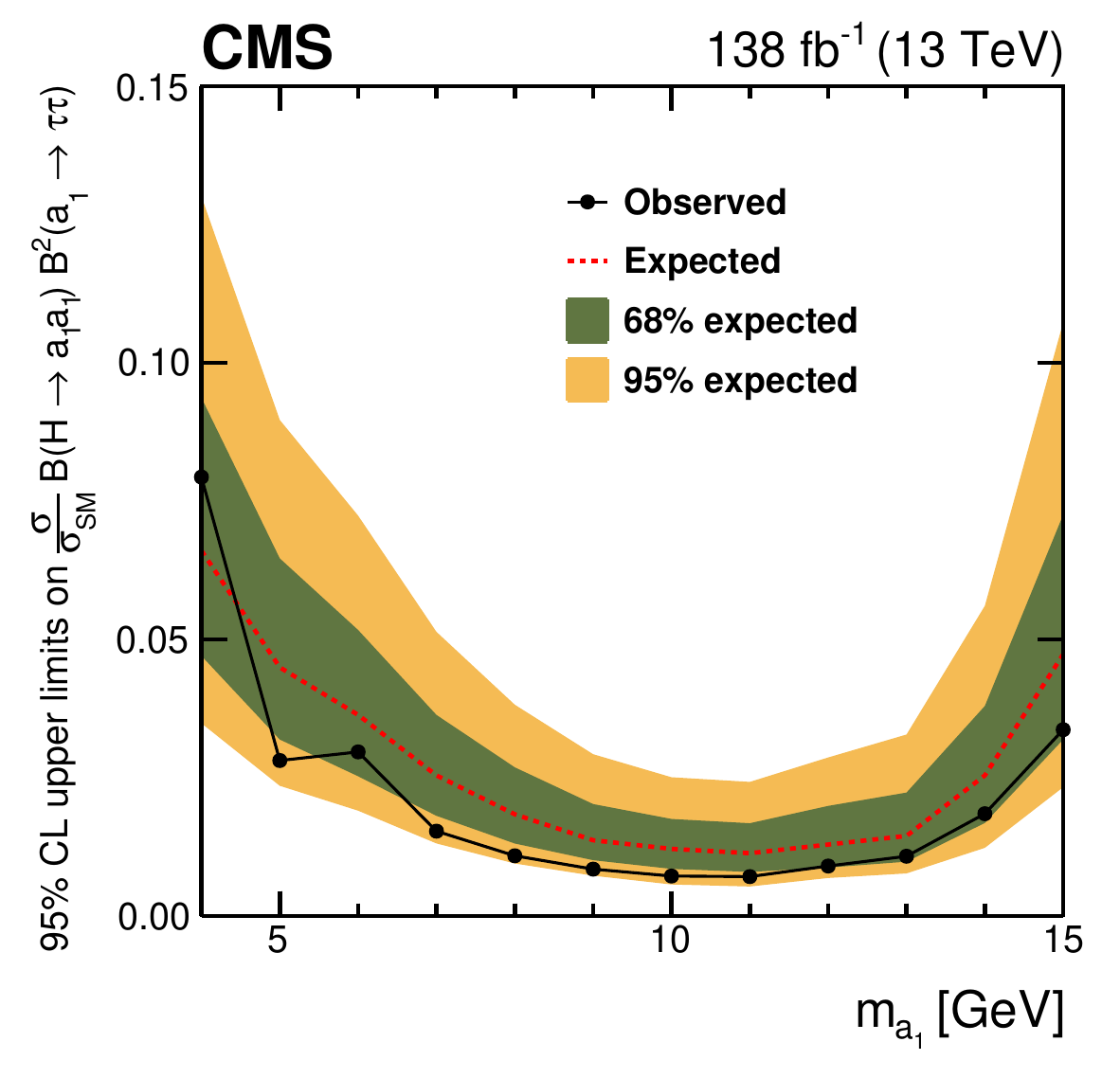}\end{minipage}
\vspace*{-1mm}
\caption{Left: expected and observed 95\%CL upper limits on ${\rm BR}(h\to Za)\times{\rm BR}(a\to\gamma\gamma)$ as a function of $M_a$ in the merged ($M_a\le2$ GeV) and resolved ($M_a>2$ GeV) categories from the ATLAS search with 139 fb$^{-1}$~\cite{ATLAS:2023HZa}. Right: observed and expected 95\%CL upper limits on $\sigma(pp\to h+X)\,{\rm BR}(h\to aa)\,{\rm BR}^2(a\to\tau\tau)$ relative to the SM Higgs cross section from the CMS search with 138 fb$^{-1}$~\cite{CMS:2025a4tau}.}
\label{fig:ALP-LHC}
\vspace*{-2mm}
\end{figure}

The exotic Higgs decays are the most direct probes of the ALP couplings to the Higgs boson. The decay $h\to Za$, with $Z\to\ell^+\ell^-$ and $a\to\gamma\gamma$, has been searched for by ATLAS with the full Run~II data, 139 fb$^{-1}$, for $0.1\le M_a\le33$ GeV, in two categories~\cite{ATLAS:2023HZa}: a merged one for $M_a\le2$ GeV, in which the two photons are reconstructed as a single cluster in the calorimeter, and a resolved one for larger masses. No excess is observed, and the upper limits on ${\rm BR}(h\to Za)\times{\rm BR}(a\to\gamma\gamma)$ are of order $10^{-2}$ in the merged category and about $10^{-3}$ in the resolved one, as shown in the left panel of Fig.~\ref{fig:ALP-LHC}. The decay $h\to aa$ has been searched for in many final states, as discussed in \S\ref{sec:NMSSM-searches}; for an ALP with couplings to leptons and a mass between 4 and 15 GeV, the most sensitive channel is $h\to aa\to4\tau$, combined with $2\mu2\tau$. The CMS search with 138 fb$^{-1}$ sets upper limits on $\sigma(pp\to h+X)\,{\rm BR}(h\to aa)\,{\rm BR}^2(a\to\tau\tau)/\sigma_{\rm SM}$ ranging from about 0.01--0.02 for $M_a\approx8$--12 GeV to about 0.07 at 4 and 15 GeV, as shown in the right panel of Fig.~\ref{fig:ALP-LHC}~\cite{CMS:2025a4tau}.

The ATLAS $h\to Za$ result can be translated into constraints on the ALP effective couplings, as shown in the right panel of Fig.~\ref{fig:ALP-constraints}. For fixed values of the $haZ$ coupling, $|C_{Zh}^{\rm eff}|/\Lambda$ between 0.05 and 0.4 TeV$^{-1}$, the search excludes the regions of the $[m_a,|C_{\gamma\gamma}|/\Lambda]$ plane indicated by the blue hatched areas, assuming that the ALP decays into photons before reaching a distance of 33 mm from the interaction point. These regions, for ALP masses between about 0.1 and 30 GeV, lie between those probed by the beam--dump experiments at low masses and couplings and those probed by LEP and by the $(g-2)_\mu$ measurement at higher couplings, and they were not accessible before. This illustrates the complementarity between the exotic Higgs decays and the other probes of the ALP couplings, the former being sensitive to the product of the couplings to the Higgs boson and to photons.

\subsubsection{Singlet scalar and pseudoscalar resonances}
\label{sec:2.1.3}

~~~~\underline{Lagrangian and interactions}.

In the previous subsections, we have considered a scalar singlet mixing with the SM Higgs boson and a light pseudoscalar singlet in the form of an ALP. We now consider heavier scalar and pseudoscalar singlet resonances that do not mix with the Higgs doublet, and the scenario in which both are simultaneously present, which leads to striking phenomenological features, in particular when one of the two states is much lighter than the other.  

A double scalar scenario can be realized for example by introducing a complex field $\phi$ that can be decomposed into a scalar and pseudoscalar components as $\phi \to \frac{1}{\sqrt{2}}(H+iA)$. The model can be described by the following Lagrangian
\bea
\mathcal{L}_\phi =\partial_\mu \phi \partial^\mu \phi^{*}+\mu_\phi^2
|\phi|^2-\lambda_\phi |\phi|^4 + \epsilon_\phi^2 \phi^2 \, . \label{eq:lag_dyn_a} 
\eea 
The scalar field $\phi$ is charged under a global U(1) symmetry spontaneously broken by a vev $v_\phi$, with $v^2_{\phi}=\mu_{\phi}^2/\lambda_{\phi}$, acquired by its scalar component which generates the mass term $M_H=\sqrt{2\lambda_\phi} v_\phi$ for the state $H$. The pseudoscalar component acquires a mass from the explicit mass term $\epsilon_{\phi}$. For $\epsilon_{\phi} \ll \mu_{\phi}$, one has $M_A=\epsilon_\phi$ and $A$ can be identified with the pseudo--Goldstone boson associated with the U(1) symmetry~\cite{Mambrini:2015nza}.  

In the absence of mixing of $\phi$ with the SM Higgs doublet $\Phi$, the couplings of the new states to the SM fermions and gauge bosons must be generated in two ways, both effective and non--renormalizable, which lead to different phenomenologies. The minimal one is an effective interaction of the $H$ or $A$ state, denoted by $\phi$, with the top quark only, 
\begin{eqnarray}
\mathcal{L}_{\rm Yuk} \supset - g_{Htt} \; \bar{t}t H \ \ {\rm or} \quad i g_{Att} \; \bar{t} \gamma_5 t A \, , \quad g_{\phi t t}= {m_t}/{v} \times \hat g_{\phi t t}    , 
\label{SP}
\end{eqnarray}
which can be generated via a dimension--5 or higher operator for instance~\cite{Alanne:2017ymh}.  The coupling is normalized to the SM Higgs Yukawa coupling ($v$ is the SM vev). These interactions induce couplings of the $\phi$ states to gluons, photons and massive gauge bosons through triangle diagrams involving the top quark.  The interactions can be described through the following effective Lagrangian~\cite{Chu:2012qy,Mambrini:2015wyu,Backovic:2015fnp,DEramo:2016aee}
\begin{align}
& \mathcal{L}_{H}=c_{\rm gg}^H H G_{\mu \nu}G^{\mu \nu}+c_{\rm WW}^H H W_{\mu \nu}W^{\mu \nu}+c_{\rm ZZ}^H H Z_{\mu \nu}Z^{\mu \nu}+c_{\rm Z\gamma}^H H F_{\mu \nu}Z^{\mu \nu}+c_{\rm \gamma \gamma}^H H F_{\mu \nu}F^{\mu \nu} , \nonumber\\
& \mathcal{L}_{A}=c_{\rm gg}^A A G_{\mu \nu}\tilde{G}^{\mu \nu}+c_{\rm WW}^A A W_{\mu \nu}\tilde{W}^{\mu \nu}+c_{\rm ZZ}^A A Z_{\mu \nu}\tilde{Z}^{\mu \nu}+c_{\rm Z\gamma}^A A F_{\mu \nu}\tilde{Z}^{\mu \nu}+c_{\rm \gamma \gamma}^A A F_{\mu \nu}\tilde{F}^{\mu \nu} ,
\label{eq:phi-couplings}
\end{align}
with $F_{\mu \nu}\!=\! (\partial_\mu A_\nu \!-\! \partial_\nu A_\mu)$ being the field strength of the photon field $A_\mu$, $\tilde{F}_{\mu\nu}=\epsilon_{\mu \nu \rho \sigma} F^{\rho \sigma}$ and likewise for the SU(3) and SU(2) gauge fields. Using the form--factors $A_{1/2}^{\phi}(\tau_F)$ given in chapter~1, eq.~(\ref{eq:formfactors}),  the coefficients $c^{H,A}_{XX}$  will read,   for a given $\phi XX$ induced coupling, 
\beq
c_{XX}^{\phi=H,A} \propto {\alpha^*}/({8 \pi}) \times A_{1/2}^\phi(\tau_F).
\label{eq:cXX-singlet}
\eeq 
Here, $\alpha^* \!=\! \alpha_s$ for $c_{gg}^\phi$  and 
$\alpha^* \!= \!\alpha$ for the couplings to the electroweak states. An alternative is to have only radiatively induced couplings between the singlet fields and the SM particles, generated for instance by a full family of vector--like fermions as the one introduced at the end of \S 1.3.3. The resulting effective interactions between $H/A$ and the SM gauge bosons are then induced by triangle loop diagrams involving these new fermions.

\underline{Phenomenology of the $H/A$ resonances and searches at the LHC}.
 
We now discuss the phenomenology of these singlet scalar or pseudoscalar states that do not mix
with the SM Higgs\footnote{These singlet scalars gained some popularity when a significant excess of diphoton events (which turned out to be a statistical fluctuation)  was observed at the end of Run~I by both ATLAS and CMS at an invariant mass of about 750 GeV; we will thus use such a mass value as an example in several instances.}. At tree--level, they couple only to the top quark or the vector-like fermions, while the $\phi$ couplings to gauge bosons are generated through the exchange of these heavy fermions.  We discuss below two important ones: the $\phi gg$ coupling which allows the production of the $\phi$ state at proton
colliders in the by far dominant gluon fusion mechanism $gg \to \phi$, and  the $\phi \gamma \gamma$ coupling which allows its detection in the cleanest channel $\phi \to \gamma \gamma$. Considering the effective Lagrangian eq.~(\ref{eq:phi-couplings}),  the partial widths of the $\phi=H/A$ resonance  into two gluons and two photons read 
\beq
\Gamma (\phi \to \gamma \gamma) = \frac{(c^\phi_{\gamma\gamma})^2}{64 \pi^2} M_\phi^3    \, , \ \ \  
\Gamma (\phi \to g g) = \frac{(c^\phi_{gg})^2}{8 \pi^2} M_\phi^3\, . 
\eeq
If only these two decays are present, or when the gluonic decay is by far dominant compared to the electroweak ones, one would have a branching ratio for the photonic decay 
\beq 
{\rm BR}(\phi  \to \gamma \gamma) = \frac{ \Gamma (\phi \to \gamma \gamma) }
{\Gamma (\phi \to \gamma \gamma) + \Gamma (\phi \to g g) } \approx 
\frac{ \Gamma (\phi \to \gamma \gamma) }{ \Gamma (\phi \to g g)  } \approx 
\frac18 \frac{ (c^\phi_{\gamma\gamma})^2  }{ (c^\phi_{gg})^2 } \, ,
\eeq
leading to  ${\rm BR}(\phi  \to \gamma \gamma) \approx 10^{-1}$ if $c^\phi_{ 
\gamma\gamma} \approx  c^\phi_{gg}$. However, $c^\phi_{gg}$ is in principle an 
order of magnitude larger than $c^\phi_{ \gamma\gamma}$  as it involves the
strong interaction coupling instead of the electromagnetic one. Note also that, in general, decays into $WW,ZZ$ 
and $Z\gamma$ final states also occur through similar effective couplings given
by eq.~(\ref{eq:phi-couplings}). 

\begin{figure}[!h]
\centering
\vspace*{-2mm}
\includegraphics[width=0.65\textwidth]{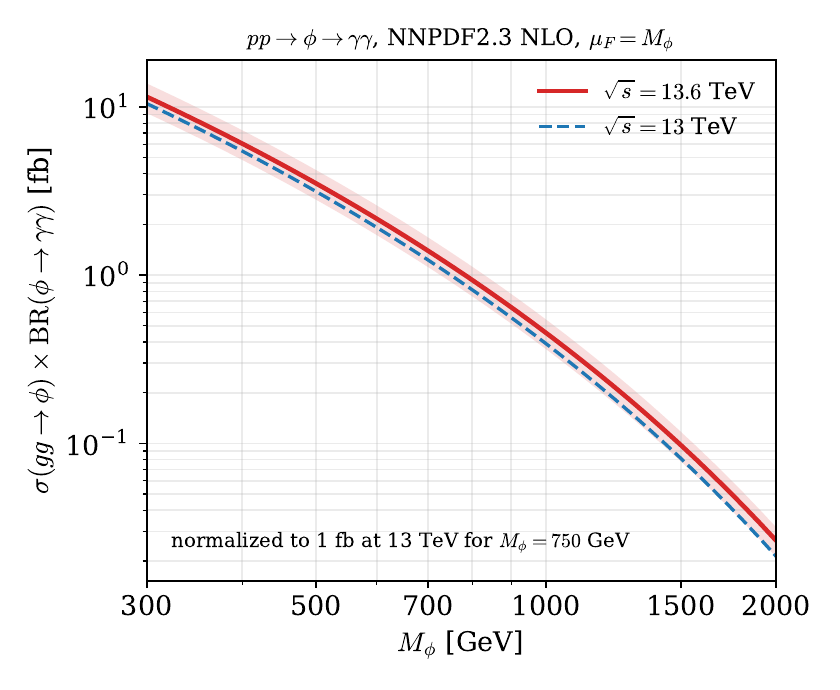}
\vspace*{-2mm}
\caption{The production cross section times branching ratio $\sigma(gg\to\phi)\times{\rm BR}(\phi\to\gamma\gamma)$ at the LHC with $\sqrt s=13.6$ TeV and 13 TeV as a function of the resonance mass, assuming fixed couplings normalized to $\sigma\times{\rm BR}=1$ fb at 13 TeV for $M_\phi=750$ GeV; NNPDF2.3 NLO PDFs with $\mu_F=M_\phi$ are used and the band indicates a 20\% scale and PDF uncertainty.}
\label{fig:ggPhi}
\vspace*{-2mm}
\end{figure}

For the production of the $\phi$ resonance at $pp$ colliders, one should focus  
on the gluon fusion mechanism $gg\to \phi$. Additional processes like
Higgs--strahlung $q\bar q\to \phi W, \phi Z$ (as well as $\phi \gamma$) and
vector boson fusion $qq \to \phi qq$ involve the electroweak $\phi VV$ couplings
and will have much smaller cross sections in principle. At leading--order, the
cross section $\sigma(gg\to \phi)$ of the partonic subprocess is proportional to
the  $\phi \to gg$ partial width: 
\bea   
\sigma(pp \to \phi) = \frac{1}{M_\phi s} C_{gg} \Gamma(\phi \to gg) \, :~ C_{gg} =  \frac{\pi^2}{8}
\int_{M_\phi^2/s}^{1} \frac{dx}{x} g(x)g(\frac{M_\phi^2}{s x} ) \, ,  
\eea   
where $g(x)$ is the gluon PDF inside the proton at a
factorization scale $\mu_F$. Assuming that the $\phi$ state will be detected
through its clean  photonic decay mode, the $gg \to \phi \to \gamma \gamma$
cross section times branching ratio for different c.m. energies 
can be obtained directly from a value of its rate  at a given
energy simply by rescaling the $gg$ luminosity. Assuming, for instance,  this
rate to be $\sigma \times {\rm BR}=1$~fb at $\sqrt s=13$ TeV for a resonance
with a mass of $M_\phi=750$ GeV, the rate at the LHC with $\sqrt s=13.6$ TeV is shown in Fig.~\ref{fig:ggPhi} as a function of $M_\phi$, using the NNPDF2.3 NLO PDFs~\cite{Ball:2013hta} with the factorization scale $\mu_F=M_\phi$ (the scale and PDF uncertainties are about 20\%). For fixed couplings, the rate decreases from about 10 fb at $M_\phi=300$ GeV to 0.03 fb at 2 TeV, and it increases by about 14\% from 13 to 13.6 TeV and by about 25\% from 13 to 14 TeV for $M_\phi=750$ GeV, while it would increase by almost two orders of magnitude at a 100 TeV collider, as will be discussed in chapter~4.

\begin{figure}[!h]
\vspace*{-.2cm}
\centerline{
\includegraphics[scale=0.45]{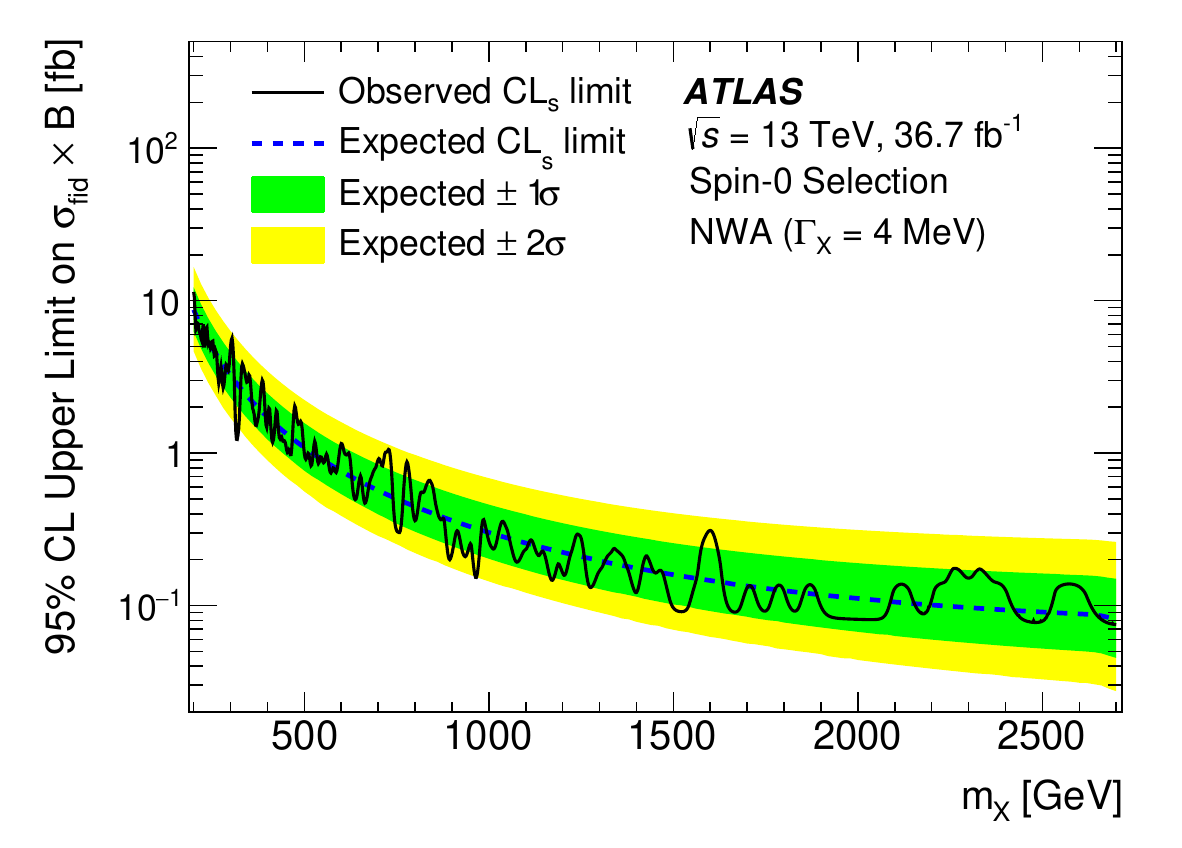}\hspace*{-.4cm}
\includegraphics[scale=0.45]{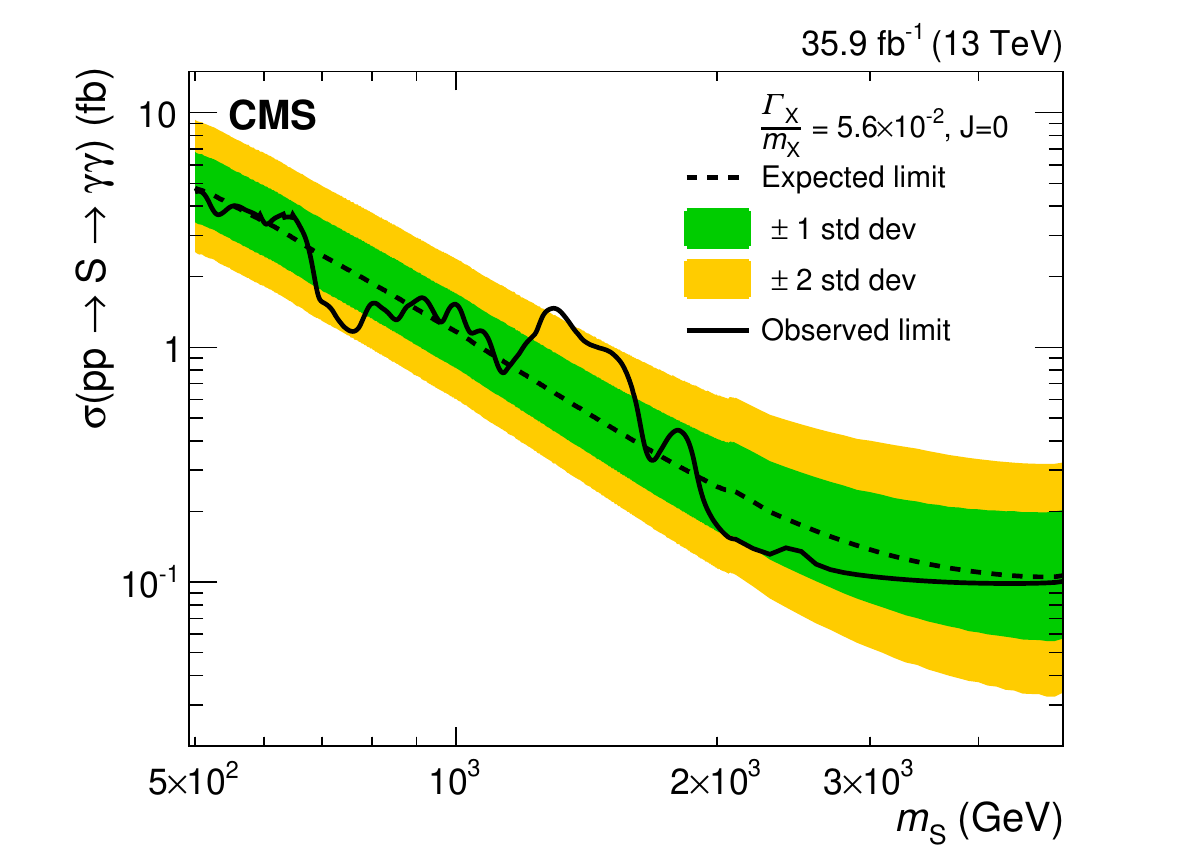}
}
\vspace*{-.3cm}
\caption{95\%CL upper limits on the gluon--gluon fusion cross section times the two-photon branching ratio at $\sqrt s = 13$ TeV with about 36 fb$^{-1}$ data for a spin--zero resonance as a function of its mass. The ATLAS analysis (left) assumes a width $\Gamma_\phi = 4$ MeV \cite{Aaboud:2017yyg} and the CMS one (right) considers a width to mass ratio of  $\Gamma_\phi/M_ \phi=5.6 \times 10^{-2}$ \cite{Sirunyan:2018wnk}. }
\label{fig:Hsing-ggpp}
\vspace*{-.3cm}
\end{figure}

Searches for diphoton resonances have been conducted by ATLAS and CMS and, except
for the notorious bump at an invariant mass of about 750 GeV observed at Run~I
which faded away with more statistics, no significant excess has been observed,
setting strong limits on heavy scalar (as well as other) resonances. Example of analyses 
are displayed in Fig.~\ref{fig:Hsing-ggpp} from
searches by ATLAS (left) and CMS (right) at $\sqrt s=13$ TeV and about 36
fb$^{-1}$ data. The expected and observed exclusion limits and their $1\sigma$
and $2\sigma$ bands for spin--0 resonances produced in gluon--gluon fusion and
decaying in two photons are shown as a function of the mass. In the  ATLAS case,
very narrow resonance with a constant width of 4 MeV is assumed, approximately
corresponding to a $\phi$ state coupling only with top quarks with a not too
large Yukawa. In the CMS case, the width to mass ratio is taken to be equal to
5.6\%, which can be reached e.g. if the resonance decays into top quarks with
a large Yukawa coupling. For a 1 TeV resonance, cross sections times branching
ratios below $\approx 0.3$ fb for a narrow width and  $\approx 1$ fb for a large
width have been excluded.

\begin{figure}[!h]
\vspace*{-2mm}
\centerline{\hspace*{-3mm}
\includegraphics[width=0.499\textwidth]{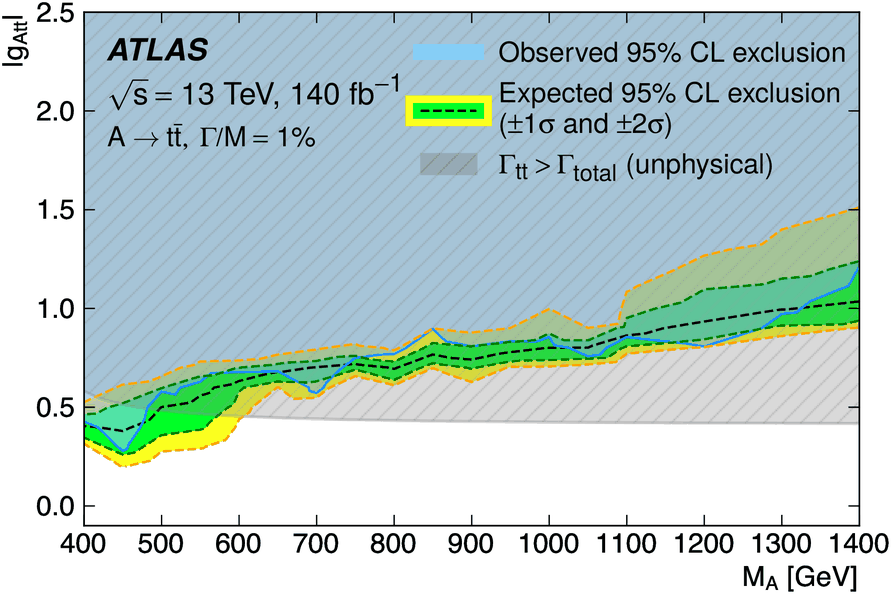}\hspace*{-3mm}
\includegraphics[width=0.499\textwidth]{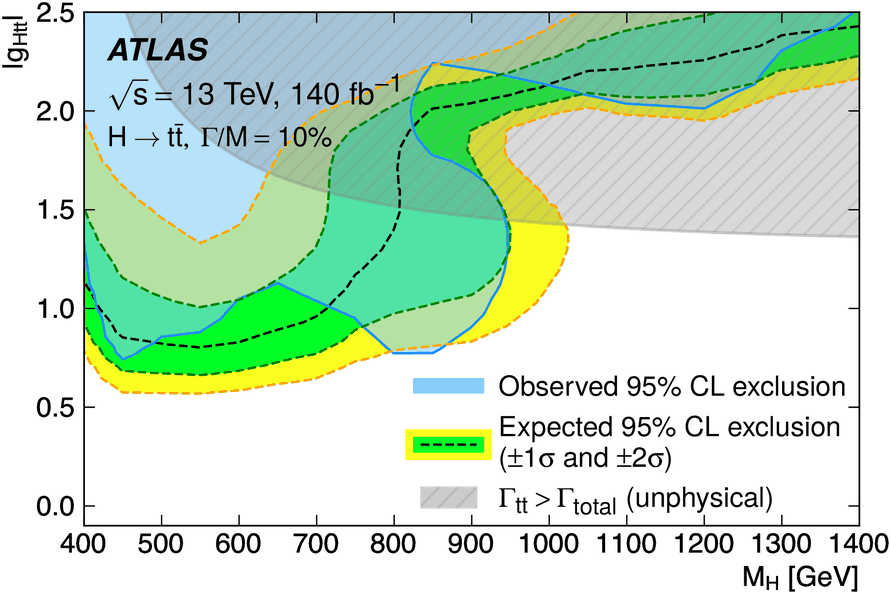}
}
\vspace*{1mm}
\caption{ATLAS constraints on the coupling $g_{\phi tt}$ as a function of the Higgs mass $M_\phi$ in the search for spin-0 resonances decaying into $t\bar t$ pairs with 140 fb$^{-1}$ data at the LHC: the pseudoscalar $A$ case with a total width to mass ratio of 1\% (left) and the scalar $H$ case with a ratio of 10\% (right); from \cite{ATLAS:2024vxm}. 
}
\label{fig:Phitt}
\vspace*{-2mm}
\end{figure}

The other important search channel is $\phi \to t\bar t$ and it has been performed by ATLAS using the 140 fb$^{_1}$ data of Run II. The results are shown for an $A$ (left) and an $H$ (right) resonance in Fig.~\ref{fig:Phitt} in the plane formed by the resonance mass $M_\Phi$ and its reduced couplings to top quarks, $g_{\phi tt}$. The constraints are similar in the $H$ and $A$cases but  they depend crucially on the total width of the resonance: the narrow width scenario $\Gamma/M =1\%$ (left) is more constrained that the case of a wide resonance with $\Gamma/M =10\%$ (right).

\underline{Interference effects in the $\gamma\gamma$ and $t\bar t$ channels}

In the searches for such resonances, the $gg \! \to \! \phi \! \to \!  \gamma\gamma$ 
signal and the $gg\to \gamma\gamma$ continuum QCD background which consists of a box diagram, will interfere~\cite{Dicus:1994bm,Djouadi:2016ack}.  Both lead to contributions that have  an imaginary part: in the signal if the fermion in the loop has a mass $m_F \leq \frac12  M_\phi$ (as is the case of the top for $M_\phi \gsim 350$ GeV) and, in the background as the main contribution in the box is due to light quarks. The
interference will not only affect the signal to background ratio, but it will
significantly change the line--shape  of the $\phi$ resonance. 

\begin{figure}[!h]
\vspace*{-.2cm}
\centerline{\hspace*{-5mm}
\includegraphics[scale=0.21]{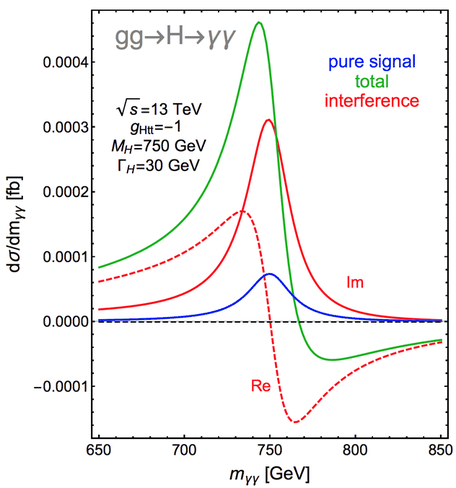}
\includegraphics[scale=0.105]{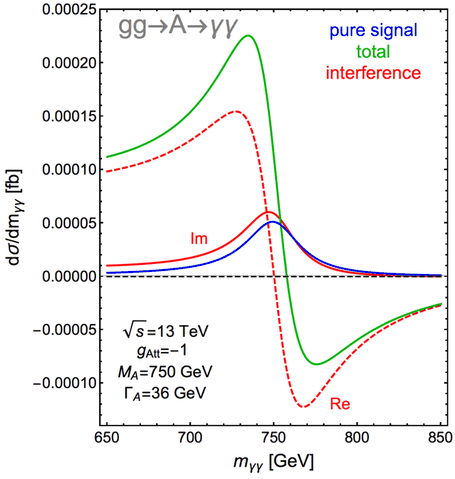}
\includegraphics[scale=0.185]{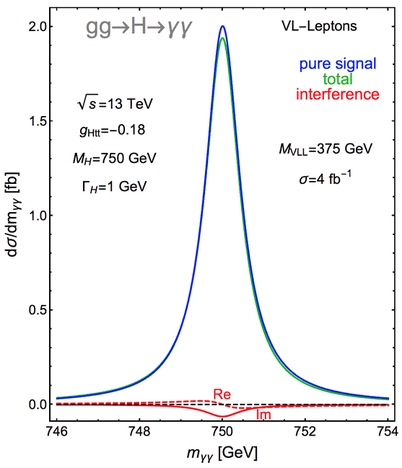}
\includegraphics[scale=0.092]{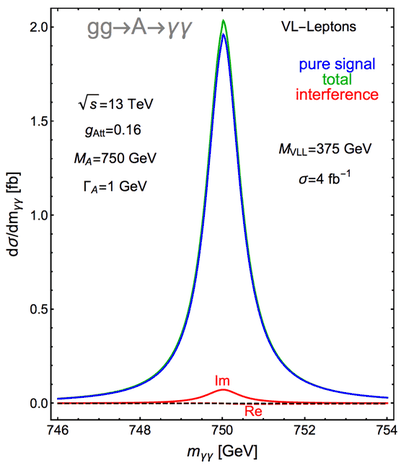}
}
\vspace*{-.1cm}
\caption{The contributions to the line--shapes of a scalar $H$ or a pseudoscalar $A$ with mass $M_H\!=\!M_A\!=\!750$~GeV in the process $gg \to \phi \to \gamma \gamma$. In the two figures at the left,  the total widths are $\Gamma_H \approx 30$~GeV  and $\Gamma_A \approx 36$~GeV while in the two on the right, we have  $\Gamma_H\!=\!\Gamma_A\!=\!1\;$GeV with a coupling leading to a large rate of $\sigma\!=\!4$ fb. Shown are the rates with the pure signal only, the interference  and the total rate including the interference ~\cite{Djouadi:2016ack}.}
\label{Hsing_gg_inter}
\vspace*{-4mm}
\end{figure}

This is illustrated in Fig.~\ref{Hsing_gg_inter} which shows contributions to
the line--shape of $H$ and $A$  states of mass $M_\phi= 750$ GeV in the $gg\!\to\! H/A \!\to \!\gamma \gamma$ process. We assume two scenarios: one in which $\Phi$ interacts only with the top quark with a coupling $g_{\phi tt}=1$ leading  to total widths $\Gamma_A (\Gamma_H)\! 30\, (36)$ GeV.
In a second scenario, we consider vector-leptons with $m_{\rm VLL}=375$ GeV in the loops,
 giving a rate of 4 fb at
$\sqrt s=13$ TeV (the famous bump which is by now excluded). The
coupling is tiny $g_{H (A)tt}\!=\!-0.16\,(-0.18)$ giving a small width,  $\Gamma_\phi\! \approx \!\Gamma (\phi \!\to \! t \bar
t)=1$ GeV. 

In all cases, the $\phi$ lineshapes are shown without  and with interference in the real and
imaginary parts. When only the top is present, Im$(I)$ is important and leads to a much larger rate than with the pure signal. Re($I)$ is also large and changes sign at the nominal $M_\phi$.
The overall combination not only changes the rate but also the shape as it
exhibits a peak slightly below $M_\phi$  and a more modest dip just above
it. When heavy VLFs with large Yukawas are present, their contributions are mostly real with a 
small imaginary part, leading to a tiny difference between  pure signal
and when the interference is included. 

\begin{figure}[!h]
\vspace*{-.5cm}
\centerline{
\includegraphics[scale=0.225]{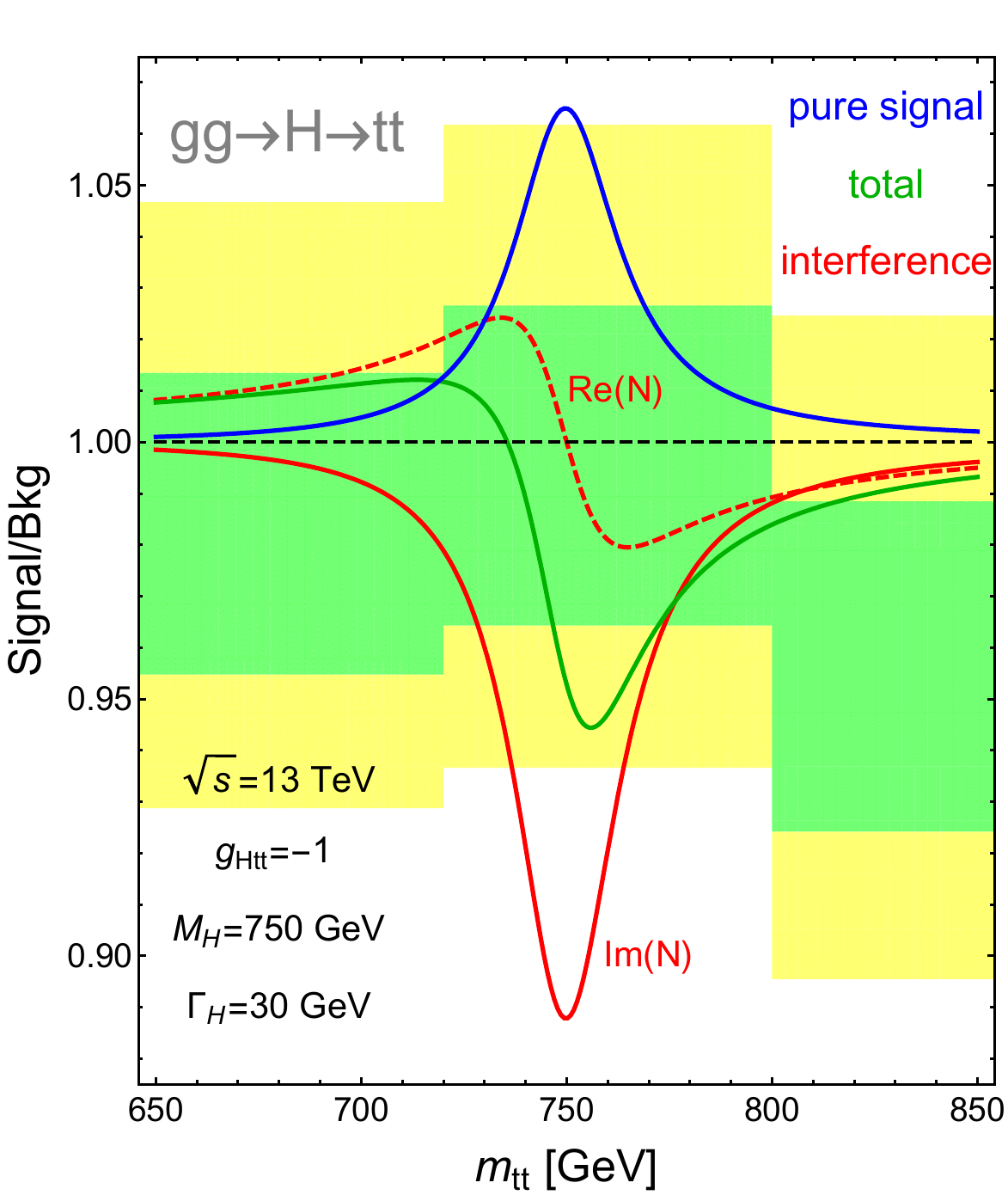}
\includegraphics[scale=0.225]{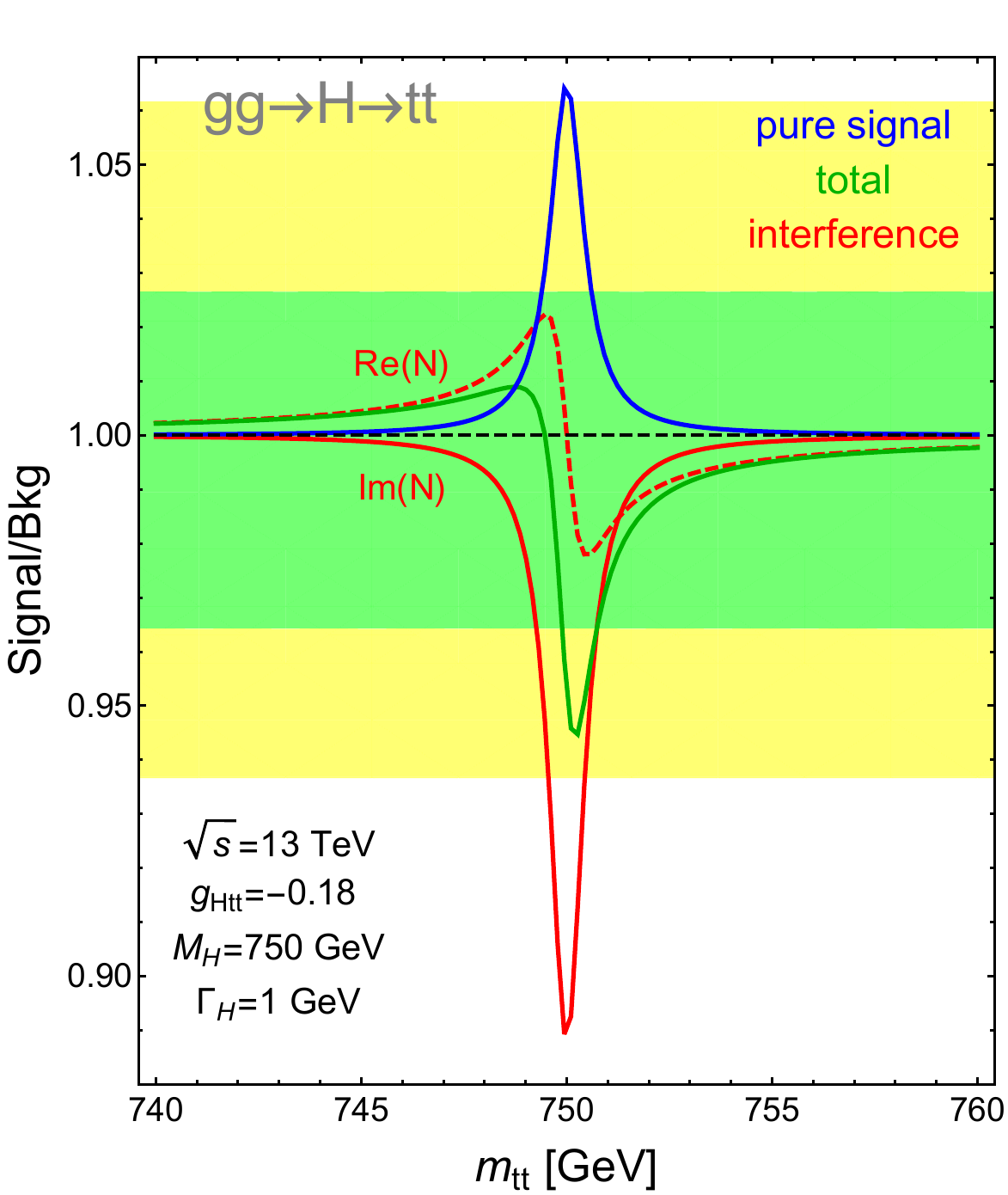}\hspace*{-2mm}
\includegraphics[scale=0.47]{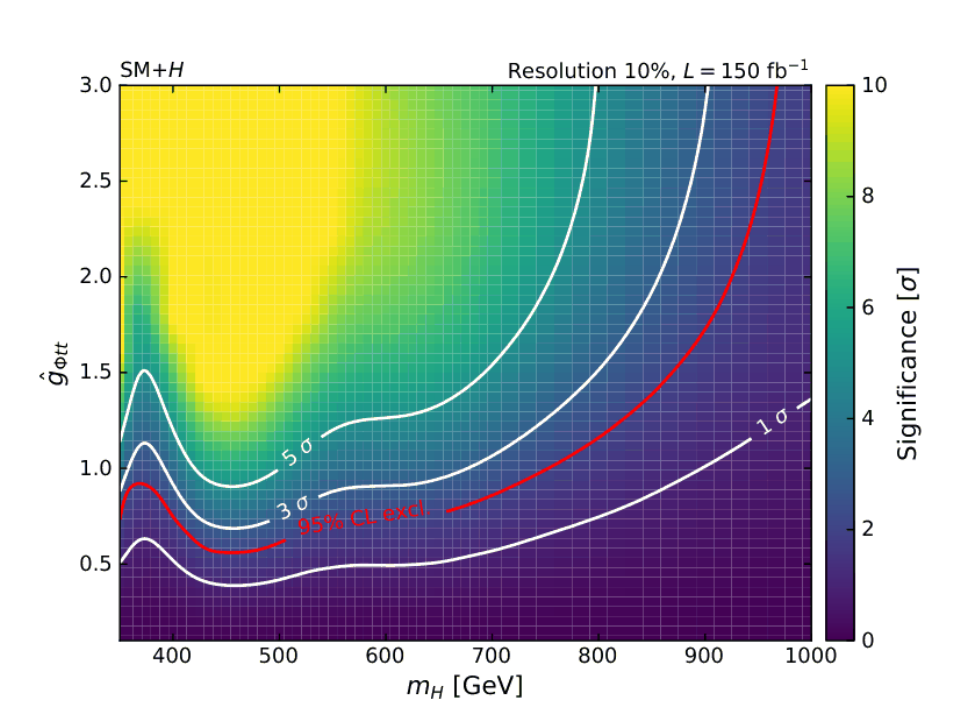}
}
\vspace*{-.2cm}
\caption{Left: the contributions to the line--shapes of a scalar $H$ with $M_H\!=\!750\;$GeV and $\Gamma_H \!=\! 30\;$GeV (left) or $\Gamma_H\!=\!1\;$GeV (right) in $gg\! \to \! H \to \! t\bar t $; shown are the rates with pure signal, interference only  and total rate including interference \cite{Djouadi:2016ack}. 
Right: expected significance in the $[M_H, \hat g_{Htt}]$ plane in the channel $gg \! \to \! H\to t\bar t \to \ell+$jets at LHC with $\sqrt s\!=\! 13$ TeV for 150 fb$^{-1}$ data and a resolution $m_{t\bar t}\!=\!10\%$; from  Ref.~\cite{Djouadi:2019cbm}.
}
\label{Hsing_tt_inter1}
\vspace*{-3mm}
\end{figure}

When the resonances are heavy and couple to the top quark, they decay into $t\bar t$, which strongly suppresses the loop--induced modes. In this case, there are also interference
effects as the signal is mainly due to $gg \to \phi \to t\bar t$ and the QCD background is dominantly $gg\to t\bar t$. The interference effects are shown in Fig.~\ref{Hsing_tt_inter1} (left and center) as a function of $m_{t\bar t}$ in the same two scenarios as before. We present the results only for $H$ as those for $A$ are similar. The ATLAS Run~I data~\cite{ATLAS:2017snw}  which do not have the interferences are included in the plots as ``Brazil'' $1\sigma$ and $2\sigma$  bands. 

One sees that the interference has a very important
impact. Its real part changes sign across the nominal $H$ mass, whereas its
imaginary part (due to the top quark loop in $gg \to H$) is larger in magnitude
and always negative. Hence, the combined effect is negative and overwhelms the
putative peak resulting finally in a dip in the $m_{t {\bar t}}$ distribution.
One notes that the dip is not symmetric about $M_H= 750$~GeV and a greater
sensitivity to interference effects could be obtained by comparing off--center
bins. Nevertheless, the dip structure in the $\Gamma_ H = 1$~GeV  case is
unlikely to be observed in view of the resolution in $m_{t {\bar t}}$.

A simulation has been performed in Ref.~\cite{Djouadi:2019cbm} on the expected sensitivity in $gg\! \to\! \phi\!=\!H/A\! \to\! t\bar t$ that leads to lepton plus jets final states.  Assuming a mass resolution of 10\% on the $t\bar t$ system,  they are displayed again in the $H$ case in Fig.~\ref{Hsing_tt_inter1} (right) in the plane $[M_H, \hat g_{Htt}]$ when only top quark loops are present with couplings between $\hat g_{Htt}=0.3$ and 3; 
the energy  $\sqrt s=13$ TeV and a luminosity of 150 fb$^{-1}$ are assumed. For $\hat g_{Htt} \approx 1$, a
$5\sigma$ discovery can be made up to $M_H \approx 500$ GeV and a $2\sigma$
sensitivity is achieved up to $M_H \approx 800$ GeV. The sensitivity drops with smaller $g_{Htt}$ and a worse
resolution on $m_{t\bar t}$. Note that the sensitivity in the
$A$ case is slightly better than for $H$, as the production rates are  higher.

When both the $H$ and $A$ resonances are present with significantly different mass values, one just needs to search for the two states independently from one another as discussed above. If the two masses are almost equal, or $|M_H- M_A|$ is smaller than the experimental resolution,
 the signals cross sections for $H$ and $A$
production have to be added and their branching ratios weighted. There
is however a notable exception: when $H$ and $A$ are
produced in the same process and decay into the same final states, the
amplitudes interfere. This  might not only change the signal rates but also
the distributions and shape of the signal to background. It would then be similar 
to the case of $\phi$ production in $gg$ fusion and its subsequent decays into diphotons or $t \bar
t$ pairs. 

\begin{figure}[!h]
\vspace*{-.5cm}
\centerline{

\includegraphics[scale=0.243]{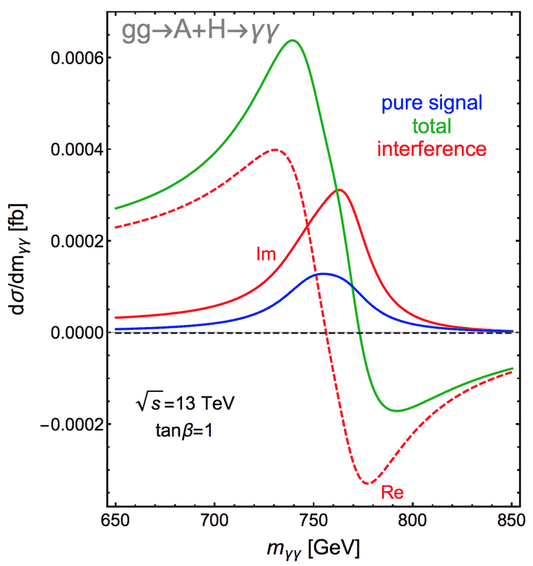}
\includegraphics[scale=0.23]{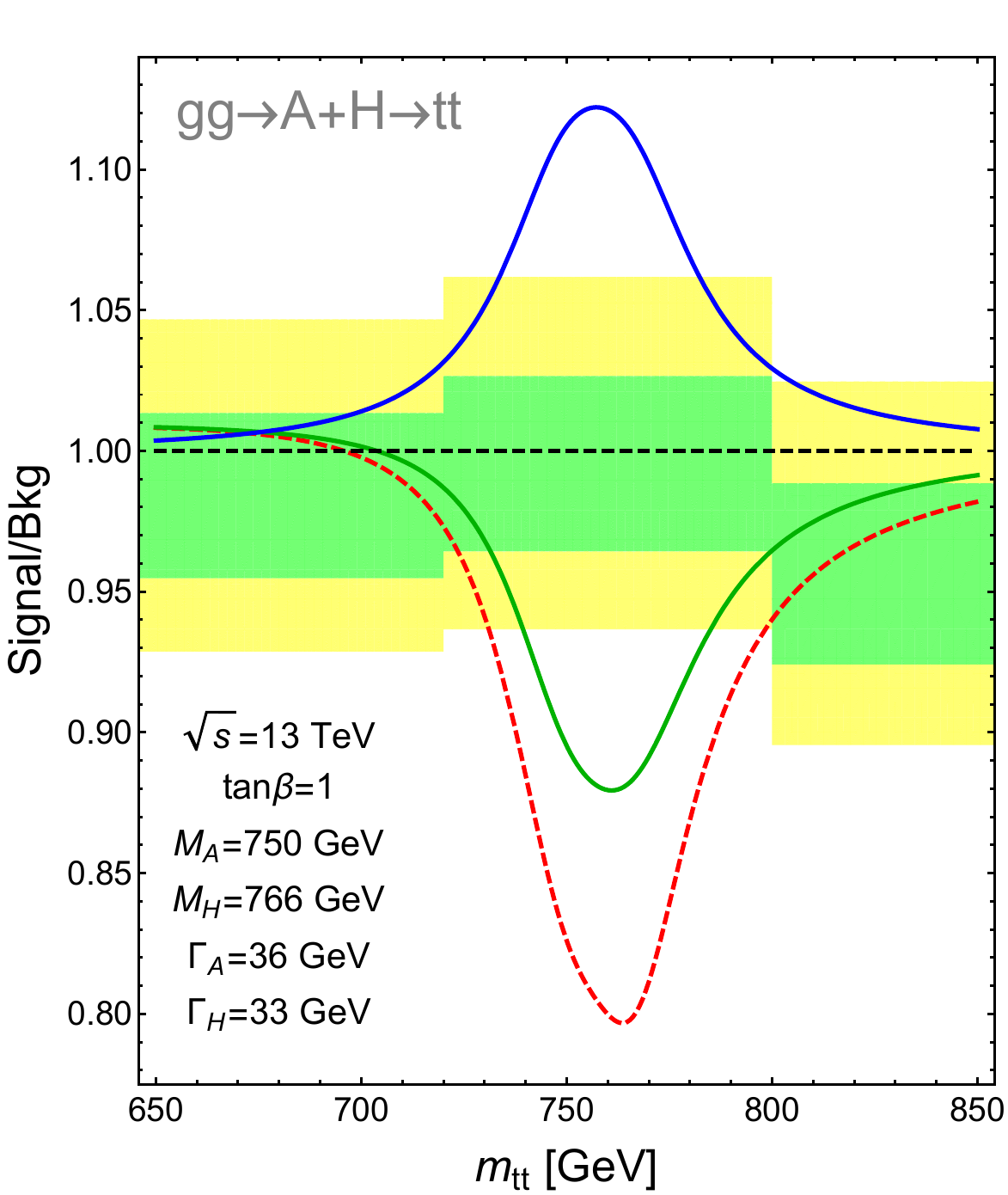}\hspace*{-2mm}
\includegraphics[scale=0.46]{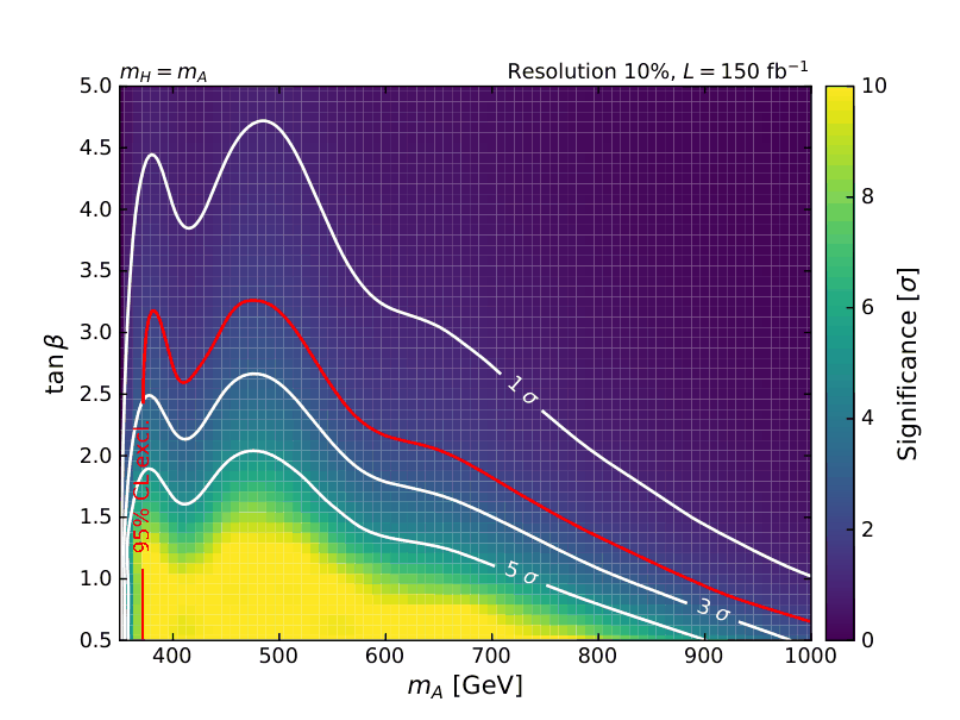}
}
\vspace*{-.1cm}
\caption{The interference effects in the line--shapes of the sum $H+A$ with masses and widths as depicted in the figures, in $gg\! \to\! H\!+\!A \! \to \! \gamma\gamma$ (left) and $t\bar t $ (center) \cite{Djouadi:2016ack}. The expected significance in the $[M_H\!=\!M_A, \tan \beta\!=\! \hat g_{\phi tt}]$ plane $gg \to H+A\to t\bar t \to \ell+$jets at $\sqrt s\!=\! 13$ TeV for 150 fb$^{-1}$ data (right) Ref.~\cite{Djouadi:2019cbm}. }
\label{Hsing_H+A_inter1}
\vspace*{-1mm}
\end{figure}

In Fig.~\ref{Hsing_H+A_inter1}, the previous analysis is repeated for the case of a simultaneous $H\!+\!A$ 
signal in $gg\!\to\! H\!+\!A \to \gamma\gamma$ (left) and $gg\to H+A\to t\bar t$ (center) including interference. The scenario features (in GeV) $M_H\!=\!766, M_A\!=\!750$ and $\Gamma_H\! \approx\! 33, 
 \Gamma_A\!=\!36$ with only loop contributions  of a top quark with  $\tan\beta\!=\!\hat g_{\phi tt}\!=\!1$. The previous features for $H$ and $A$ are amplified in this combined case, with a higher signal rate and an  interference with different structure. The sensitivity is displayed in the right figure, and it is also higher compared to the separate $H,A$ cases: for $g_{\phi tt}=1$, a
$2\, (5)\sigma$ signal should be observed for $M_H\!=\!M_A\!=\!  0.9 \, (0.7)$ TeV. 

The other scenario which leads to an interesting phenomenology in the $H\!+\!A$ context, is when the
latter is very light $M_A \ll M_H$ and even $M_A \ll M_h$.   If $A$ has very small couplings to SM fermions, its only possible decays would be the $A\to gg$ and $A\to \gamma\gamma$ modes induced by heavy VLFs loops, with a branching ratio of the latter being of the order 1\% to 10\% depending on the relative magnitude of the couplings $c_{gg}^A$ and $c_{\gamma\gamma}^A$. The only process which could allow for the
detection of the  light $A$ would be thus $pp \to h\to AA$ with $A \to
\gamma\gamma$,  the $A\to gg$ mode suffering from a too large background at such small invariant masses.
 
\underline{Searches at the LHC}.

\begin{figure}[!h]
\vspace*{-.3cm}
\centerline{
\includegraphics[scale=0.43]{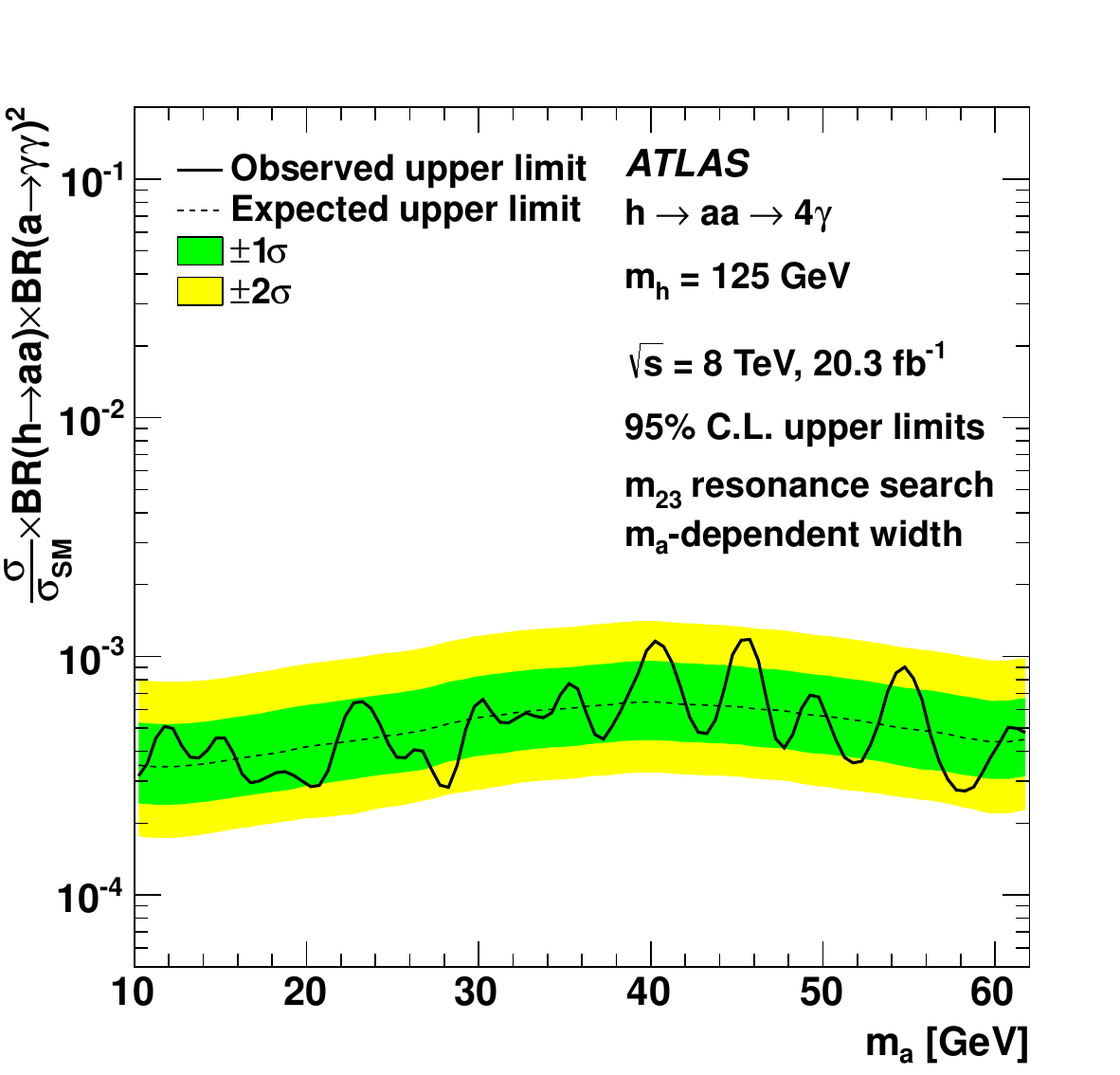}\hspace*{-3mm}
\includegraphics[scale=0.43]{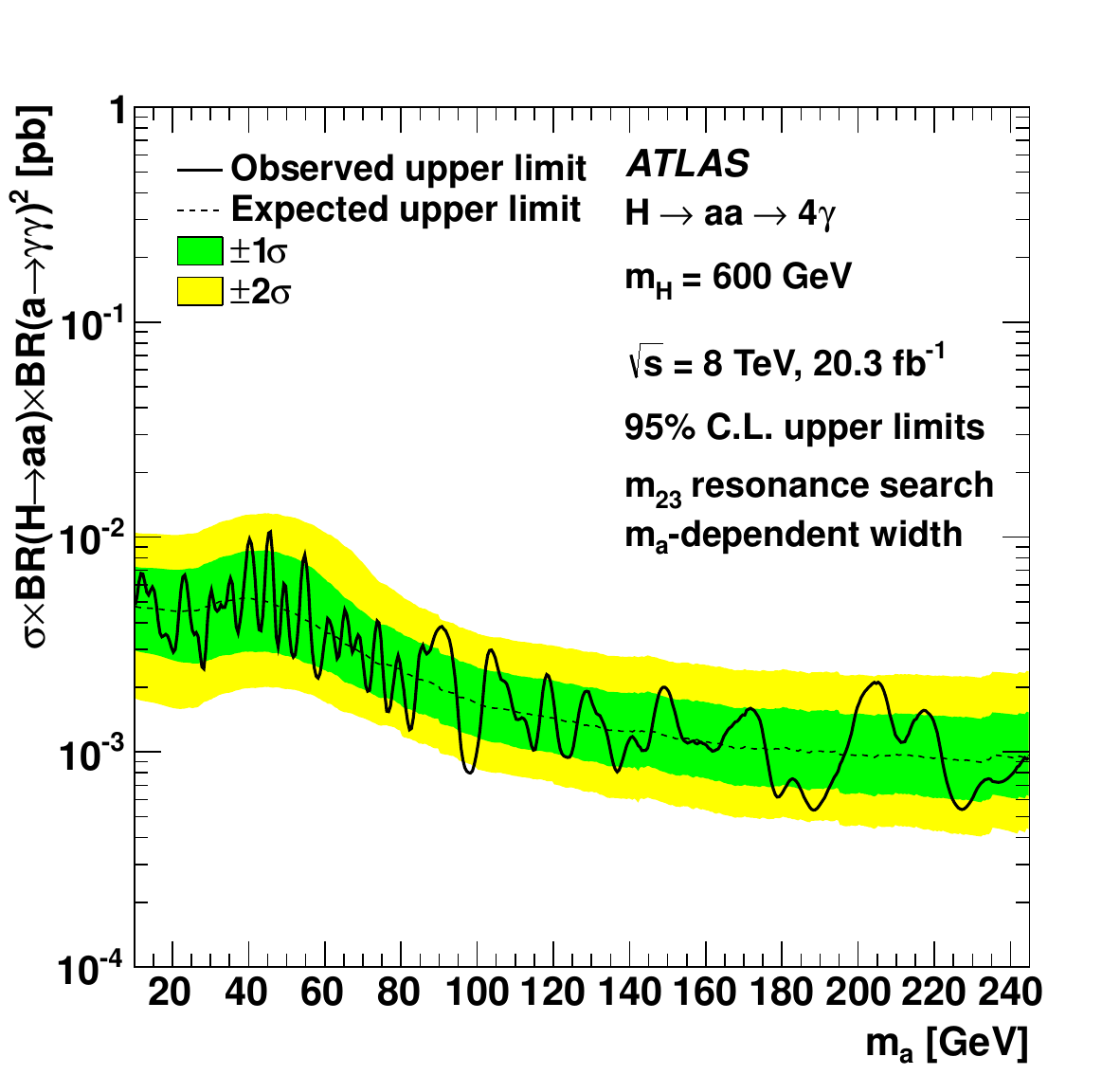}
}
\vspace*{-1mm}
\caption{95\%CL expected and observed upper limits on the $\sigma (\phi)/ \sigma_{\rm SM} \times {\rm BR} (\phi \to AA) \times  {\rm BR}^2 (A \to \gamma\gamma)$ rate, with $\phi=h$ with $M_h=125$ GeV (left) and $\phi=H$ with $M_H=600$ GeV (right),  in the search for a light pseudoscalar decaying into two photons at the LHC with $\sqrt s=8$ TeV and 20 fb$^{-1}$ data \cite{Aad:2015bua}. }
\label{Hsing-4gamma}
\vspace*{-.8cm}
\end{figure}

Multi--photon final states have been searched for at the LHC and the example of
an ATLAS analysis at $\sqrt s=8$ TeV with 20 fb$^{-1}$ data \cite{Aad:2015bua} 
is shown in Fig.~\ref{Hsing-4gamma} (left) for a resonance
decaying into four photons.  The search is performed separately for three
two--photon mass spectra defined by the three possible pairings for the photons
ordered by  $p_T$, from highest to lowest, $m_{12},m_{13}$ and $m_{23}$. For the
SM Higgs decay $h\to AA$, the mass range 10~GeV$\leq M_A \leq \frac12M_h
\simeq 62$ GeV has been considered for the pseudoscalar $A$ state.   As can be
seen, the cross section $\sigma(h)$ and BR$(h\to AA)$ multiplied by   BR$^2(A\to
\gamma\gamma)$ is constrained to be less than a fraction of a per mille. 

These searches  can be extended to address heavy singlet $H$ production and
decay into $aa$ leading to the same four photon final states. The outcome is
displayed in Fig.~\ref{Hsing-4gamma} (right) where the rate is shown for a 600
GeV $H$ resonance decaying into $AA$  states with a mass in the range 10--250
GeV.  Here, the limits are at least one order of magnitude weaker as one has to
account for the suppressed rate $\sigma(pp\to H)$ compared to the SM--like $h$
boson.  

\subsection{Two Higgs doublet models}\vspace*{-1mm}
\label{sec:2.2}

We turn now to the scenarios in which the Higgs sector incorporates two doublets of scalar fields~\cite{Lee:1973iz,Gunion:1989we,Branco:2011iw}. Two--Higgs doublet models (2HDMs) became, in particular after the discovery of 125 GeV Higgs,  among the most studied extensions of the SM as they lead to a rich phenomenology with five physical Higgs states, two CP--even $h$ and $H$, a CP--odd $A$ and two charged $H^\pm$ bosons, while preserving the relation $\rho=1$ at tree level. We first describe the model and the theoretical and indirect constraints on its parameters, including those from the measurements of the observed Higgs couplings. We then discuss the production and decays of the heavy neutral and charged Higgs bosons at hadron colliders, and finally the present constraints from their direct searches at the LHC.

\subsubsection{The 2HDM: the model and its interactions}
\label{sec:2.2.1}

~~~~\underline{Lagrangian, theoretical  constraints and spectrum}

In the 2HDM, the Higgs sector incorporates two doublets of scalar fields $\Phi_1$ and $\Phi_2$ and, assuming  CP conservation, is described by the following scalar potential
\begin{align}
\label{eq:scalar_potential}
 V(\Phi_1,\Phi_2) &= m_{11}^2 \Phi_1^\dagger \Phi_1+ m_{22}^2 \Phi_2^\dagger \Phi_2 - m_{12}^2 \left(\Phi_1^\dagger \Phi_2 + {\rm h.c.} \right)
+\frac{\lambda_1}{2} \left( \Phi_1^\dagger \Phi_1 \right)^2
+\frac{\lambda_2}{2} \left( \Phi_2^\dagger \Phi_2 \right)^2  \nonumber\\ &
+\lambda_3\left(\Phi_1^\dagger \Phi_1 \right)\left(\Phi_2^\dagger \Phi_2 \right)
+\lambda_4\left(\Phi_1^\dagger \Phi_2 \right)\left(\Phi_2^\dagger \Phi_1 \right)
+\frac{\lambda_5}{2}\left[ \left(\Phi_1^\dagger \Phi_2 \right)^2 + {\rm h.c.} \right] \, .
\end{align}
We  have assumed from the start the presence of a discrete
symmetry~\cite{Davidson:2005cw} which forbids the appearance of two additional
couplings $\lambda_{6}$ and  $\lambda_{7}$. The electroweak symmetry is broken by the vevs $v_1$ and $v_2$ acquired by the fields $\Phi_1$ and $\Phi_2$, respectively. The vevs satisfy the relation $\sqrt{v_1^2+ v_2^2}=v \simeq 246$ GeV and their ratio defines the parameter $\tan\beta =v_2/v_1$ which will play a most important role in the model. After electroweak symmetry
breaking, the two doublet fields can be decomposed as
\begin{equation}
\Phi_i=
\begin{pmatrix} \phi_i^+ \\ (v_i+\rho_i +i \eta_i)/\sqrt{2} \end{pmatrix}~,
\qquad
i=1,2.
\end{equation}
\noindent
and lead to five physical states: two CP--even states $h$ and $H$, a CP--odd state $A$ and two charged Higgs bosons, which are defined through the transformations
\begin{equation}
\label{eq:rotation2}
\left(
\begin{array}{c} \phi_1^+ \\ \phi_2^+ \end{array} \right) = \Re_\beta 
\left( \begin{array}{c} G^+ \\ H^+ \end{array} \right), \ \  
\left( \begin{array}{c} \eta_1 \\ \eta_2 \end{array} \right)= \Re_\beta 
\left( \begin{array}{c} G^0 \\ A \end{array} \right), \ \
\left( \begin{array}{c} \rho_1 \\ \rho_2 \end{array} \right)= \Re_\alpha 
\left( \begin{array}{c} H \\ h \end{array} \right) \, , 
\end{equation} 
with $\Re_X$ the rotation matrix of angle $X$ given in eq.~(\ref{eq:rotation}) 
and $G^0,G^+$ the Goldstone bosons that become the longitudinal degrees of
freedom of the SM gauge bosons. The angle $\alpha$ describes the mixing between
the two CP--even states $h$ and $H$, the former being again conventionally identified with the 125 GeV Higgs boson observed at the LHC, while the $H$ boson will be considered to be heavier in this context.  

The quartic couplings of the scalar potential eq.~(\ref{eq:scalar_potential}) can be expressed as functions of the masses of the physical states and, introducing the mass parameter $M \equiv m_{12}/(s_{\beta} c_{\beta})$ with the abbreviation $s_\beta= \sin\beta$ and $c_\beta=\cos \beta$ etc., they read
\begin{align}
\label{eq:quartic_physical}
\lambda_1 &= \frac{1}{v^2} \left[- M^2 t_\beta^2 +\frac{s^2 _\alpha}{c^2_\beta} M_h^2 +\frac{c^2_\alpha}{c^2_\beta}M_H^2 \right],   \quad
\lambda_2 = \frac{1}{v^2} \left[ -\frac{M^2 }{t^2_\beta}+\frac{c^2_\alpha}{s^2_\beta}M_h^2+\frac{s^2_\alpha}{s^2_\beta}M_H^2 \right],  \\
\lambda_3 &= \frac{-1}{v^2} \left[M^2 \!-\! 2 M_{H^{\pm}}^2 \!-\! \frac{s_{2\alpha}}{s_{2\beta}}( M_H^2-M_h^2) \right], \,  
\lambda_4 = \frac{1}{v^2} \left[ M^2 \!+\! M_A^2 \!-\! 2 M_{H^{\pm}}^2 \right], \,
\lambda_5  = \frac{1}{v^2} \left[ M^2 \!-\! M_A^2 \right]. \nonumber
\end{align}
They should comply with a series of constraints which, with the help of eq.~(\ref{eq:quartic_physical}), translate into bounds on the masses $M_A,M_H,M_{H^{\pm}}$ as functions of the angles $\alpha$ and $\beta$. The most
relevant bounds are as follows~\cite{Kanemura:2004mg,Becirevic:2015fmu}:

\noindent $\bullet$   the scalar potential should be bounded from below:
\begin{equation}
\label{eq:up1}
\lambda_{1,2} > 0, \; \lambda_3 > -\sqrt{\lambda_1\lambda_2} \; \; {\rm and} \; \lambda_3 + \lambda_4 - \left|\lambda_5\right| > -\sqrt{\lambda_1\lambda_2} \; ;
\end{equation}

\noindent $\bullet$  $s$--wave tree--level unitarity should be satisfied (we use $\lambda_{ij}^\pm \!= \!\lambda_i\! \pm\! \lambda_j$) ~\cite{Kanemura:1993hm,Akeroyd:2000wc,Ginzburg:2005dt,Deshpande:1977rw}:
\begin{equation}
\label{eq:up2}
\left| a_{\pm} \right|, \left| b_{\pm} \right|, \left| c_{\pm} \right|, 
\left| d_\pm \right| , \left| e_\pm \right| , 
\left| f_{\pm} \right|  < 8\pi,
\end{equation}
\begin{align}
a_{\pm} &= \frac{3}{2}\lambda^+_{12} \pm \sqrt{\frac{9}{4}(\lambda^-_{12})^2 + (2\lambda_3 + \lambda_4)^2},
   \  
b_{\pm}  = \frac{1}{2}\lambda^+_{12}  \pm \sqrt{(\lambda^-_{12})^2 + 4\lambda_4^2},  \\
c_{\pm} &= \frac{1}{2}\lambda^+_{12} \pm \sqrt{ (\lambda^-_{12} )^2 + 4\lambda_5^2}, \
d_{\pm} = \lambda_3 + 2\lambda_4 \mp 3\lambda_5, \ e_\pm = \lambda_{35}^\mp , \  f_\pm = \lambda_{34}^\pm.  \; \notag 
\end{align}

\noindent $\bullet$  $v_1$ and $v_2$ should be global minima  for the scalar potential~\cite{Barroso:2013awa}:
\begin{equation}
\label{eq:vacuum_2HDM}
m_{12}^2 \left(m_{11}^2-m_{22}^2 \sqrt{\lambda_1/\lambda_2}\right)\left(\tan\beta-\sqrt[4]{\lambda_1/\lambda_2}\right)>0 \; ; 
\end{equation}

\noindent $\bullet$  the electroweak vacuum should remain stable~\cite{Ferreira:2004yd,Barroso:2012mj}:
\begin{align}
& m_{11}^2+\frac{\lambda_1 v^2 \cos^2\beta}{2}+\frac{\lambda_3 v^2 \sin^2\beta}{2}=\tan\beta \left[m_{12}^2-(\lambda_4+\lambda_5)\frac{v^2 \sin 2\beta}{4}\right] , \nonumber\\
& m_{22}^2+\frac{\lambda_2 v^2 \sin^2\beta}{2}+\frac{\lambda_3 v^2 \cos^2\beta}{2}=\frac{1}{\tan\beta} \left[m_{12}^2-(\lambda_4+\lambda_5)\frac{v^2 \sin2\beta}{4}\right] . 
\end{align}


The mass parameter $m_{12}$ enters only in the quartic couplings among the Higgs bosons, 
\begin{eqnarray}
 \lambda_{\phi_i \phi_j \phi_k}= g^\text{2HDM}_{\phi_i \phi_j \phi_k}/g^\text{SM}_{HHH}  = f(\alpha, \beta, m_{12}) . 
\end{eqnarray}

The mixing in the CP--even Higgs sector makes that the neutral $h$ and $H$ bosons share the coupling of the SM Higgs particle to the massive gauge bosons
$V=W,Z$  
\begin{eqnarray}
g_{hVV}= g^\text{2HDM}_{hVV}/g^\text{SM}_{HVV}= \sin(\beta-\alpha) \ , \quad 
g_{HVV}= g^\text{2HDM}_{HVV}/g^\text{SM}_{HVV}= \cos(\beta-\alpha) , 
\end{eqnarray}
while, by virtue of CP invariance,  there is no coupling of the CP--odd $A$ to vector bosons, $g_{AVV}=0$. There are also couplings between two Higgs and a vector boson which, up to a normalization factor, are complementary to the ones given above. For instance, one has
\begin{eqnarray}
g_{hAZ} = g_{h H^\pm W}=  \cos(\beta-\alpha) \ , \quad 
g_{HAZ} = g_{H H^\pm W} =  \sin(\beta-\alpha) . 
\label{eq:cplg-HHV1}
\end{eqnarray}
Finally, there are additional bosonic couplings of the charged Higgs boson which are 
simply 
\begin{eqnarray}
g_{A H^\pm W}= 1 \, ,~~ g_{H^+ H- \gamma} =  -e\, , \   g_{H^+ H^- Z} = -e \cos2\theta_W/(\sin\theta_W \cos\theta_W) . 
\label{eq:cplg-HHV2}
\end{eqnarray}

The couplings of the various Higgs bosons to the SM fermions are slightly more complicated and are described by the following Yukawa Lagrangian
\begin{align}
-{\cal L}_{\rm Yuk}^{\rm SM}& =\sum\limits_{f=u,d,\ell} \frac{m_f}{v} \left[g_{hff} \bar{f}f h +g_{Hff} \bar{f}f H-i g_{Aff} \bar{f} \gamma_5 f A \right] \notag \\
&- \frac{\sqrt{2}}{v} \left[ \bar{u} \left(m_u g_{Auu} P_L + m_d g_{Add} P_R \right)d H^+ +  m_\ell g_{A\ell\ell} \bar \nu  P_R \ell H^+  + \mathrm{h.c.} \right],
\end{align}
where $P_{L/R}=\frac12(1\mp \gamma_5)$ and  $g_{\phi ff}$ are the reduced couplings of the $\phi$ boson to up-- and down--type quarks and charged leptons normalized to the SM couplings, $g_{\phi ff}=g^\text{2HDM}_{\phi ff}/g^\text{SM}_{H ff}$~\cite{Glashow:1976nt,Paschos:1976ay,Barger:1989fj,Aoki:2009ha}. 

\begin{table}[h!]
\renewcommand{\arraystretch}{1.5}
\begin{center}
\begin{tabular}{|c|c|c|c|c|}
\hline
~~~~~~ &  ~~Type I~~ & ~~Type II~ & Lepton-specific & Flipped \\
\hline\hline 
$g_{huu}$ & $ \frac{\cos \alpha} { \sin \beta} \rightarrow 1$ & $\frac{ \cos \alpha} {\sin \beta} \rightarrow 1$ & $\frac{ \cos \alpha} {\sin\beta} \rightarrow 1$ & $ \frac{ \cos \alpha}{ \sin\beta}\rightarrow 1$ \\ \hline
$g_{hdd}$ & $\frac{\cos \alpha} {\sin \beta} \rightarrow 1$ & $-\frac{ \sin \alpha} {\cos \beta} \rightarrow 1$ & $\frac{\cos \alpha}{ \sin \beta} \rightarrow 1$ & $-\frac{ \sin \alpha}{ \cos \beta} \rightarrow 1$ \\ \hline
$g_{h\ell\ell} $ & $\frac{\cos \alpha} {\sin \beta} \rightarrow 1$ & $-\frac{\sin \alpha} {\cos \beta} \rightarrow 1$ & $- \frac{ \sin \alpha} {\cos \beta} \rightarrow 1$ & $\frac{ \cos \alpha} {\sin \beta} \rightarrow 1$  \\ \hline\hline
$g_{Huu}$ & $\frac{\sin \alpha} {\sin \beta} \rightarrow -\frac{1}{\tan\beta}$ & $\frac{ \sin \alpha} {\sin \beta} \rightarrow -\frac{1}{\tan\beta}$ & $ \frac{\sin \alpha}{\sin \beta} \rightarrow -\frac{1}{\tan\beta}$ & $\frac{ \sin \alpha}{ \sin \beta} \rightarrow -\frac{1}{\tan\beta}$ \\ \hline
$g_{Hdd}$ & $ \frac{ \sin \alpha}{\sin \beta} \rightarrow -\frac{1}{\tan\beta}$ & $\frac{\cos \alpha}{\cos \beta} \rightarrow {\tan\beta}$ & $\frac{\sin \alpha} {\sin \beta} \rightarrow -\frac{1}{\tan\beta}$ & $\frac{ \cos \alpha} {\cos \beta} \rightarrow {\tan\beta}$ \\ \hline
$g_{H\ell\ell}$ & $\frac{ \sin \alpha} {\sin \beta} \rightarrow -\frac{1}{\tan\beta}$ & $\frac{\cos \alpha} {\cos \beta} \rightarrow {\tan\beta}$ & $\frac{ \cos \alpha} {\cos \beta} \rightarrow {\tan\beta}$ & $\frac{\sin \alpha} {\sin \beta} \rightarrow -\frac{1}{\tan\beta}$ \\
\hline\hline
$g_{Auu}$ & $\frac{1}{\tan\beta}$ & $\frac{1}{\tan\beta}$ & $\frac{1}{\tan\beta}$ & $\frac{1}{\tan\beta}$
\\
\hline
$g_{Add}$ & $-\frac{1}{\tan\beta}$ & ${\tan\beta}$ & $-\frac{1}{\tan\beta}$ & ${\tan\beta}$
\\
\hline
$g_{A\ell\ell}$ & $-\frac{1}{\tan\beta}$ & ${\tan\beta}$ & ${\tan\beta}$ & $-\frac{1}{\tan\beta}$
\\
\hline
\end{tabular}
\caption{Couplings of the 2HDM Higgs bosons to fermions, normalized to those of the SM--like Higgs boson,  as a function of the angles $\alpha$ and $\beta$ and, in the case of the CP--even Higgs states,  their values in the alignment limit $\beta \!-\! \alpha \rightarrow \frac{\pi}{2}$ and in the four 2HDM configurations: Type I, Type II, Type X or lepton--specific and Type Y or flipped. }
\label{table:2hdm_type}
\end{center}
\vspace*{-5mm}
\end{table}

In a 2HDM in which the appearance of the experimentally not observed
flavor--changing neutral currents is enforced, two options are in
general  discussed for the interactions of the Higgs states with fermions
\cite{Branco:2011iw,Glashow:1976nt}: in the so--called  Type II model, the field
$\Phi_1$ generates the masses of isospin down--type fermions and $\Phi_2$ the
masses of up--type quarks (as in the MSSM). In turn, in Type I models, the field $\Phi_2$ couples
to both isospin up-- and down--type fermions.  Besides
these two types of models, we will consider two additional options in which the charged leptons
have a different behavior compared to down--type  quarks, namely the Type X or lepton
specific model in which the Higgs couplings to quarks are as in Type I but those
to leptons are as in Type II, and the Type Y or flipped model in which the previous
situation occurs but with Type I and Type II couplings reversed. The values of
the  fermion couplings  for these four flavor--conserving types of 2HDMs are
listed in Table~\ref{table:2hdm_type}.

\underline{Phenomenological constraints}

\begin{figure}[!ht]
\begin{center}
\mbox{
\subfloat{\includegraphics[width=0.23\linewidth]{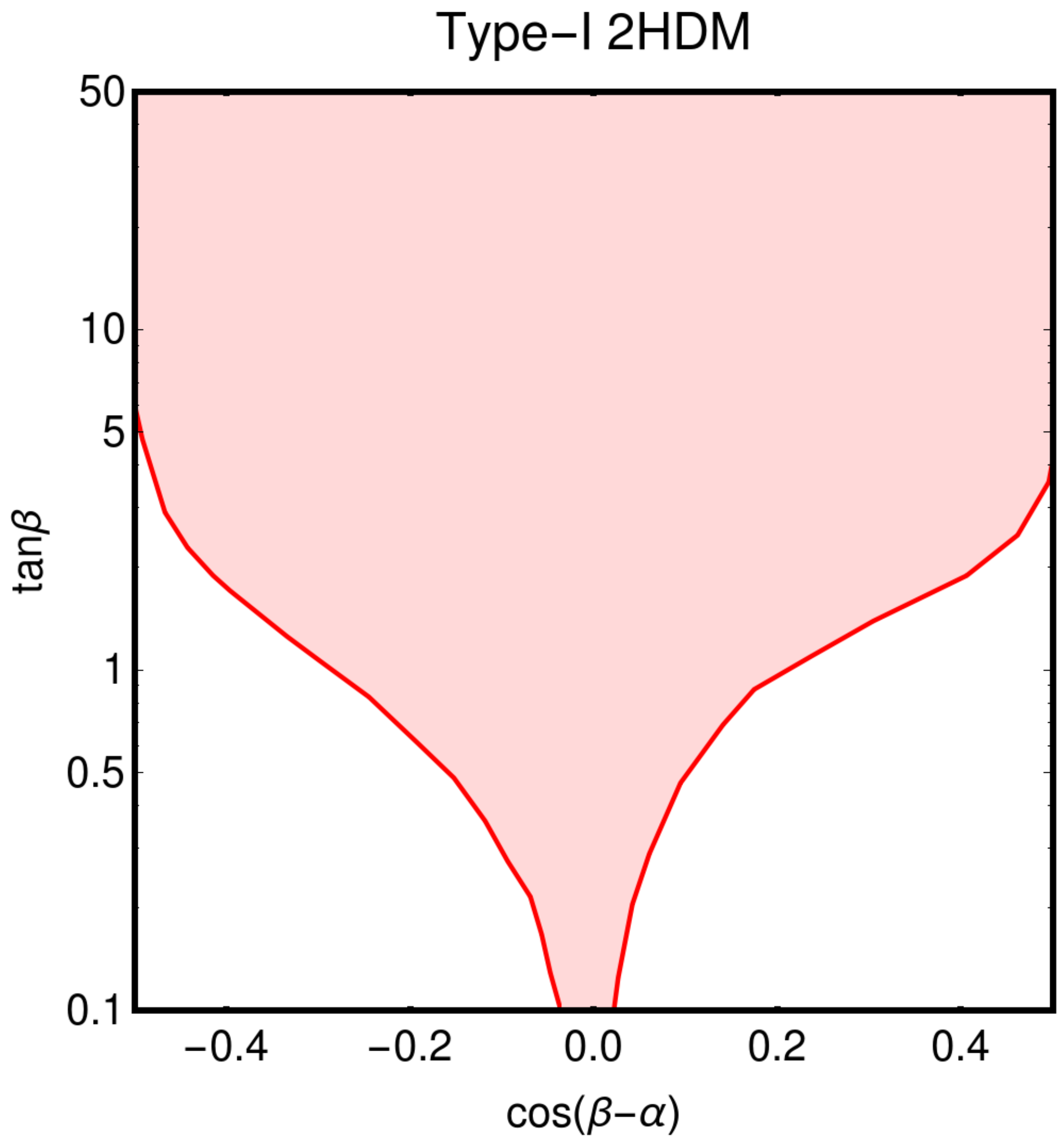}}~
\subfloat{\includegraphics[width=0.23\linewidth]{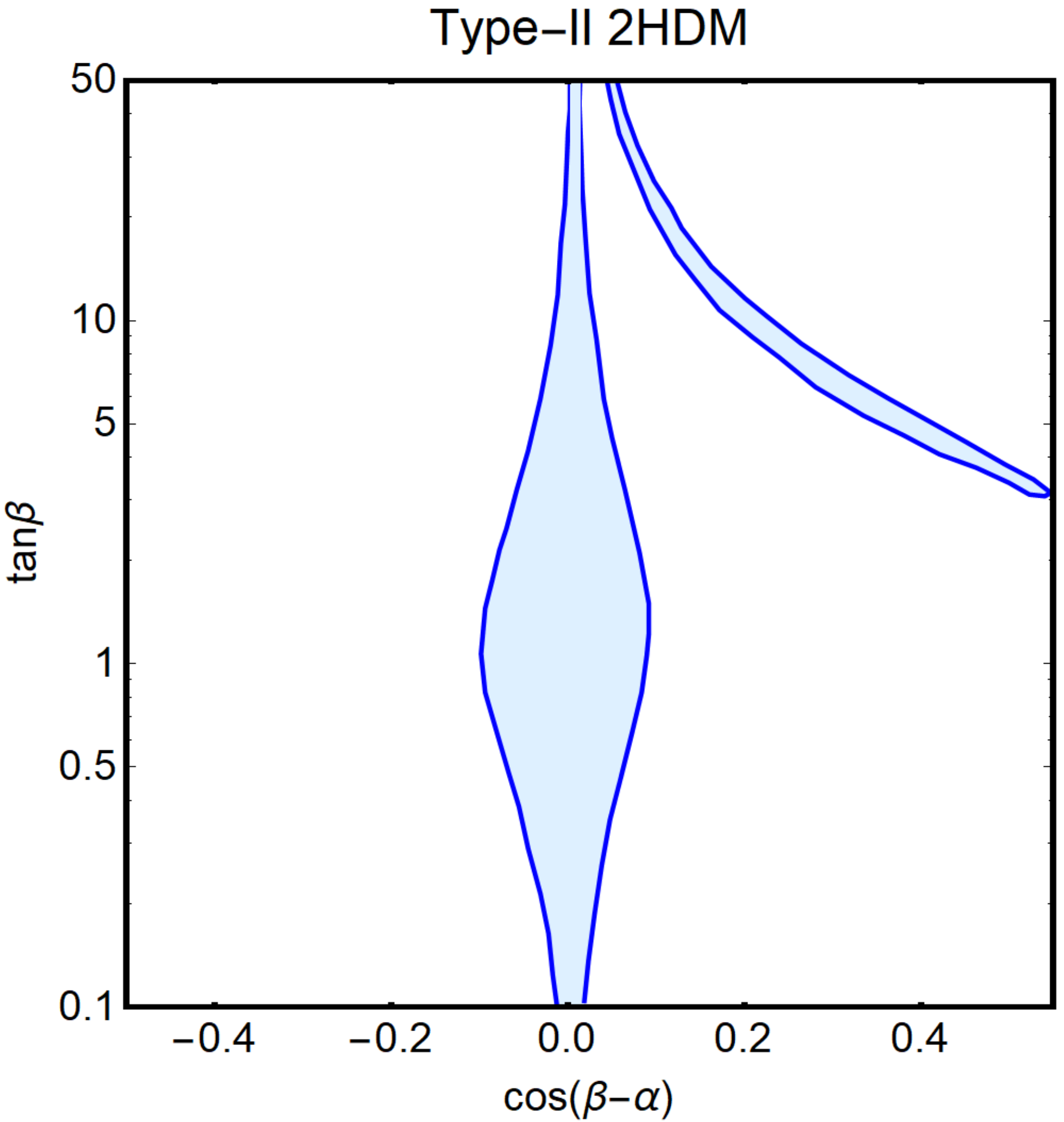}}~
\subfloat{\includegraphics[width=0.23\linewidth]{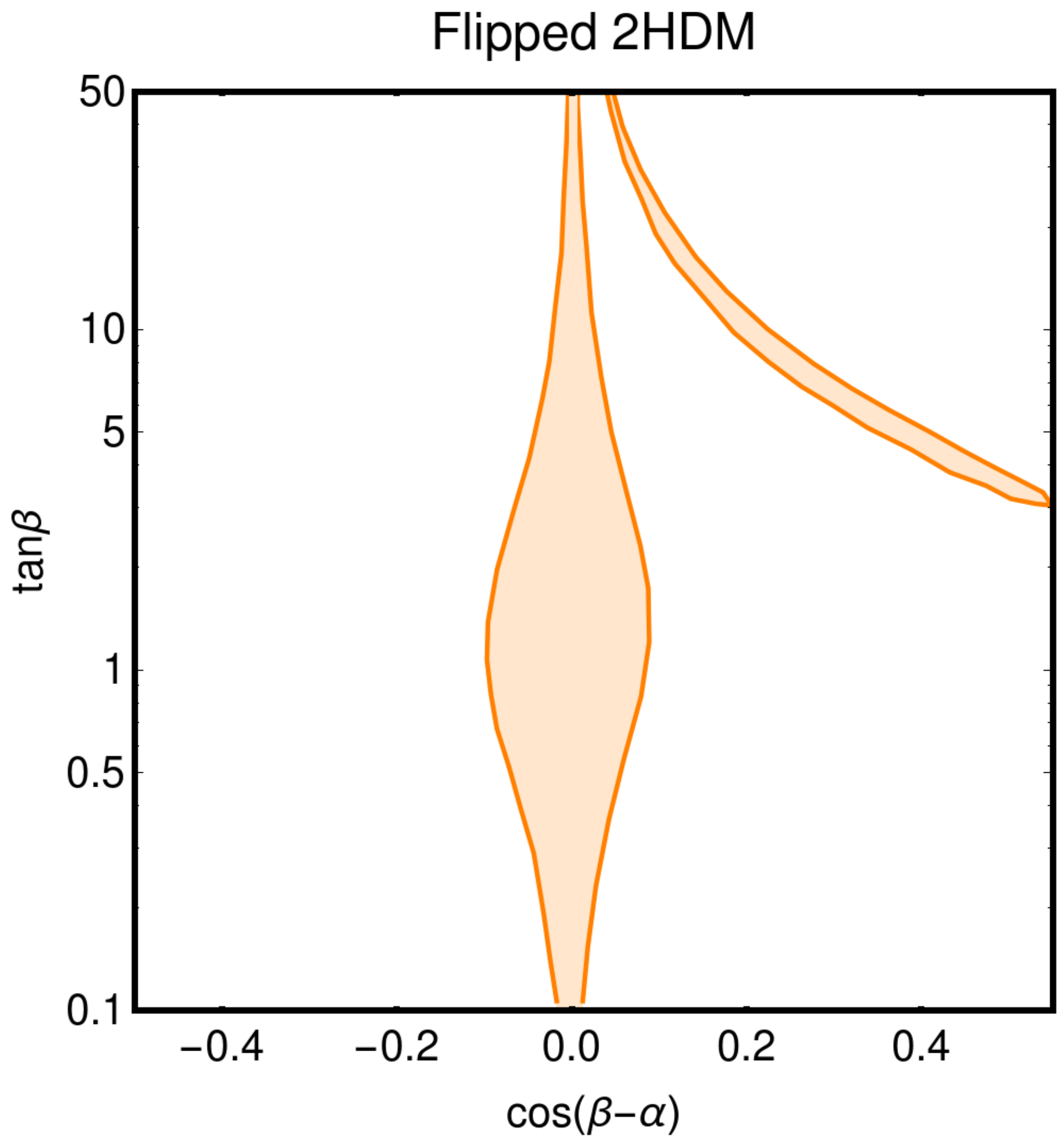}}~
\subfloat{\includegraphics[width=0.23\linewidth]{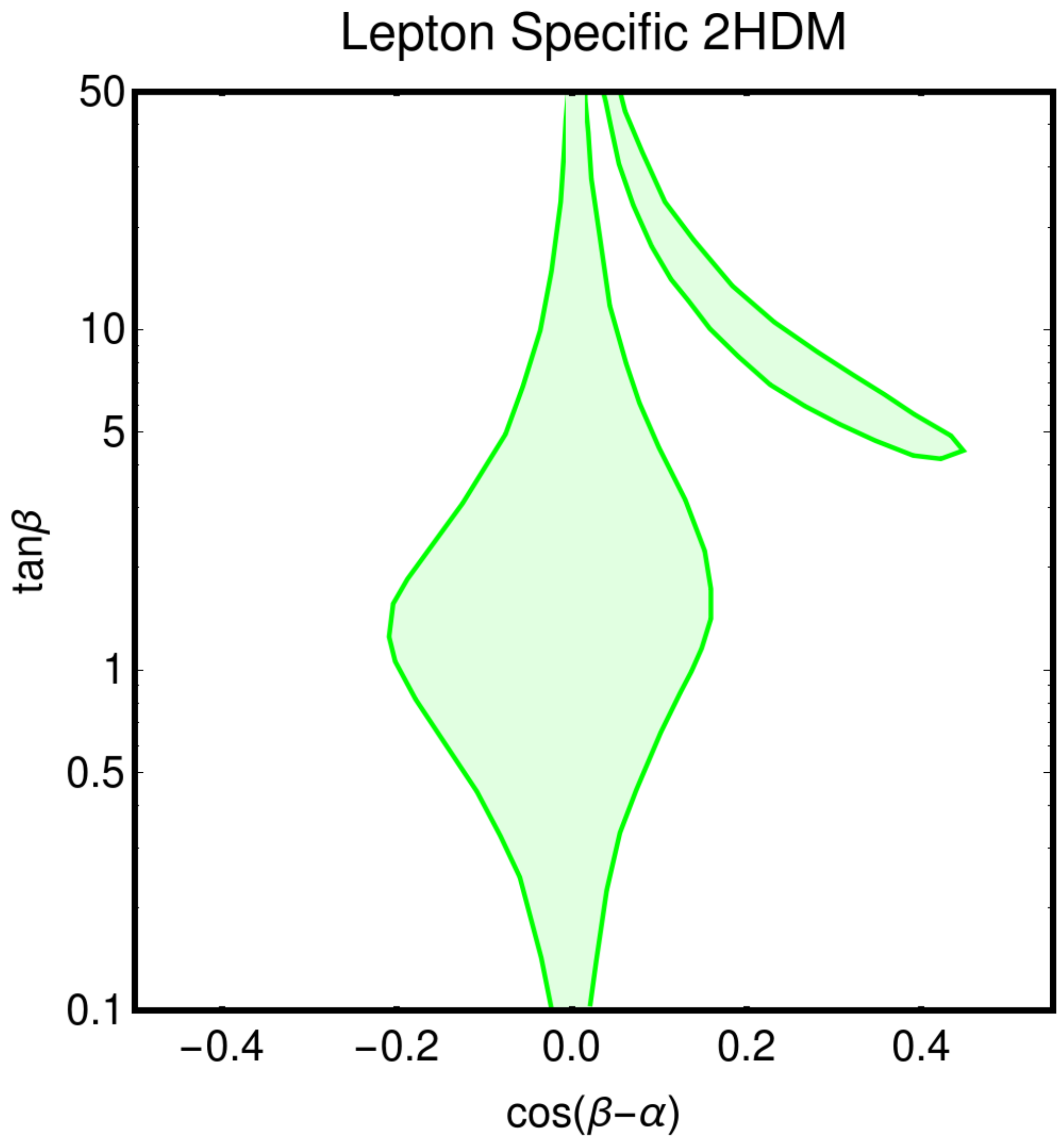}}
}
\end{center}
\vspace*{-5mm}
\caption{Allowed regions from the $h$ signal strengths as measured at the Run~I of the LHC 
in the plane  $[\cos({\beta-\alpha}), \tan\beta] $ for  the four Yukawa configurations  of the 2HDM.}
\label{fig:higgs_constr}
\vspace*{-3mm}
\end{figure}

Let us now summarize the constraints on this model, besides the theoretical ones
on the scalar potential mentioned above.   First, as discussed in section 1,
fits of the Higgs signal strengths  favor SM--like couplings for the 125 GeV
state $h$ and this implies strong constraints on the angles
$\alpha$ and $\beta$. In particular, one should have SM--like couplings of $h$
to the $W$ and $Z$ bosons so that $\kappa_V^2 \equiv \sin^2 (\beta-\alpha)$
is close to unity. We show in Fig.~\ref{fig:higgs_constr} the outcome of analysis 
performed in  Ref.~\cite{Arcadi:2022lpp}. Displayed are the regions in the $[\cos(\beta-\alpha),\tan\beta]$ plane that are allowed by the combined constraints on the Higgs signal strengths into gauge bosons, $\mu_{\gamma \gamma}, \mu_{WW}, \mu_{ZZ}$ and into bottom quark and tau lepton pairs $\mu_{bb}, \mu_{\tau \tau}$, for the four specific 2HDM realizations. Here, the experimental data at the end of Run~I have been used. 

As it should be clear from the figure, the Type I model allows for a
$\cos(\beta-\alpha)$ value  significantly  different from zero for $\tan\beta
>1$. In the other three models $\cos(\beta-\alpha)$ is, instead, forced to be
close to zero with the  exception of  narrow ``arms'' corresponding to the
so--called ``wrong-sign'' Yukawa
regime~\cite{Ferreira:2014naa,Fontes:2014tga,Ferreira:2014sld,Barroso:2013zxa}, i.e. the case in
which the couplings of the state $h$ with the down--type quarks and/or leptons
are opposite in sign but equal in absolute values with respect to the ones of a
SM--like Higgs boson. 

All constraints from the SM--like $h$ signal strengths can be simultaneously
satisfied in the so--called  alignment limit, $\beta-\alpha = \frac{\pi} {2}$ \cite{Pich:2009sp,Craig:2013hca,Carena:2013ooa,Bernon:2014nxa,Dev:2014yca,Bernon:2015qea}.  In this case,
the couplings of the CP--even $h$ and $H$ states to gauge bosons are such that
$g_{hVV}=1$ and $g_{HVV}=0$ and, hence,  there is no couplings of $H$ with the
$W$ and $Z$ bosons as it is automatically the case for  the $A$ state when CP
conservation in the scalar sector is assumed. The Higgs couplings to fermions in
this alignment limit are also listed in  Table~\ref{table:2hdm_type}. As can be
seen, the couplings of the  $h$ state are also SM--like in this case, 
$g_{huu}=g_{hdd}=g_{h\ell\ell} \to 1$, while the couplings of the CP--even $H$ state
reduce to those of the pseudoscalar $A$ boson. In particular, besides the fact
that there is no $H$ coupling to vector bosons, $g_{HVV} \to g_{AVV} =0$,  the
couplings to up--type fermions are $g_{Huu} = \cot \beta$ while those to
down--type fermions are, respectively,    $g_{Hdd} = \cot \beta$ and  $g_{Hdd} =
\tan \beta$ in Type I and II models, for instance. 

As for the couplings between two Higgs bosons and one gauge boson, all those
involving the $h$ state  such as $g_{hAZ}$ and $g_{hH^\pm W^\mp}$ tend to zero 
in the limit $\beta-\alpha=\frac\pi2$, while those involving the $H$
boson, such as $g_{HAZ}$ and $g_{HH^\pm W^\mp}$, tend to unity. Finally, the two most important  triple couplings among the CP--even Higgs bosons simplify to
\begin{align}
\lambda_{hhh} & = 1 \, , \  \lambda_{Hhh} = 0 \, ,  
\end{align}
meaning again that the triple $h$ coupling is SM--like, while there is no $Hhh$
coupling at the tree--level. The other triple couplings, which will depend on the additional parameter $m_{12}$, can be ignored as they do not affect our discussion here. 

\begin{figure}[!h]
\centering
\includegraphics[width=0.45\textwidth]{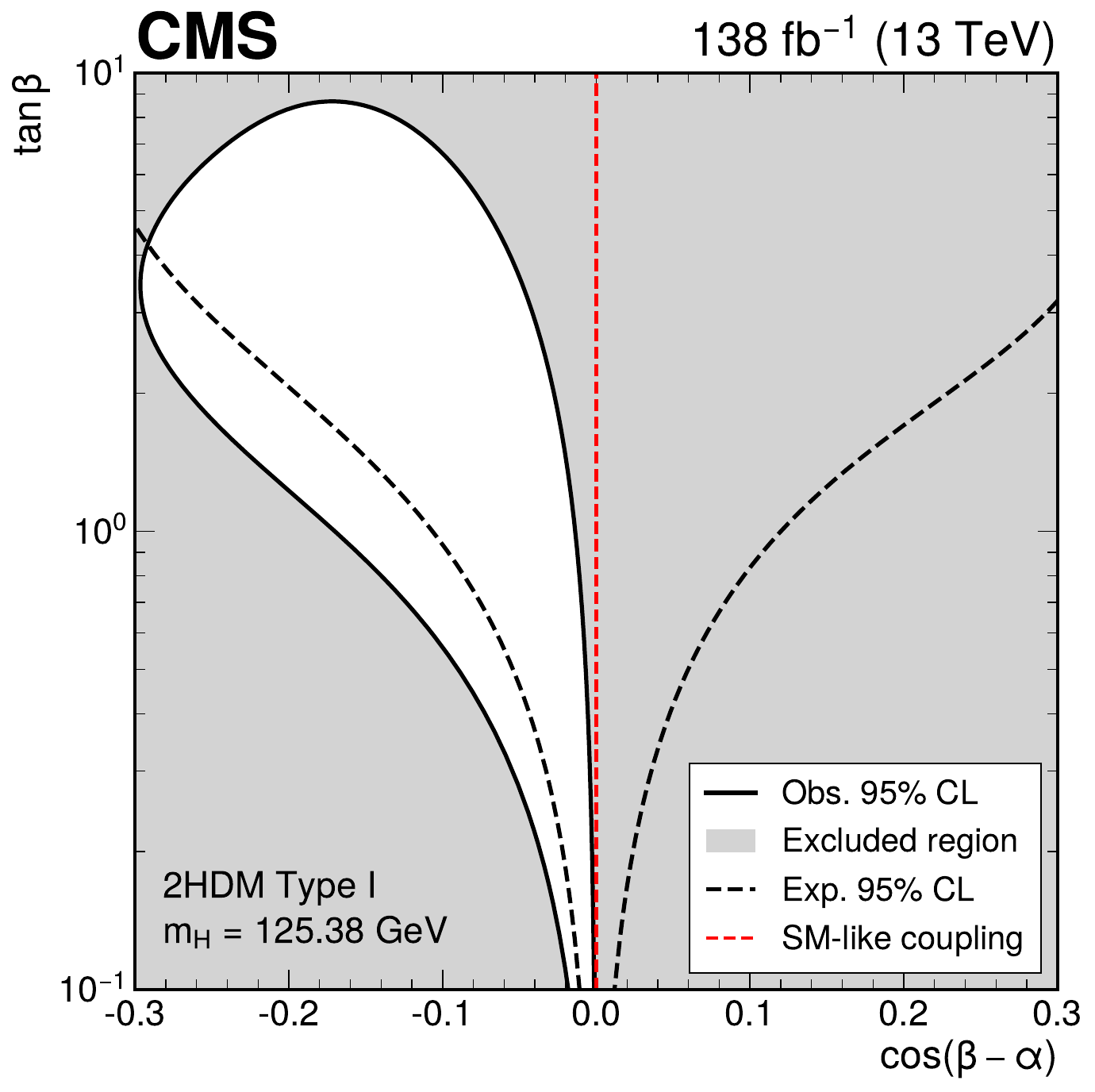}\hspace*{4mm}
\includegraphics[width=0.45\textwidth]{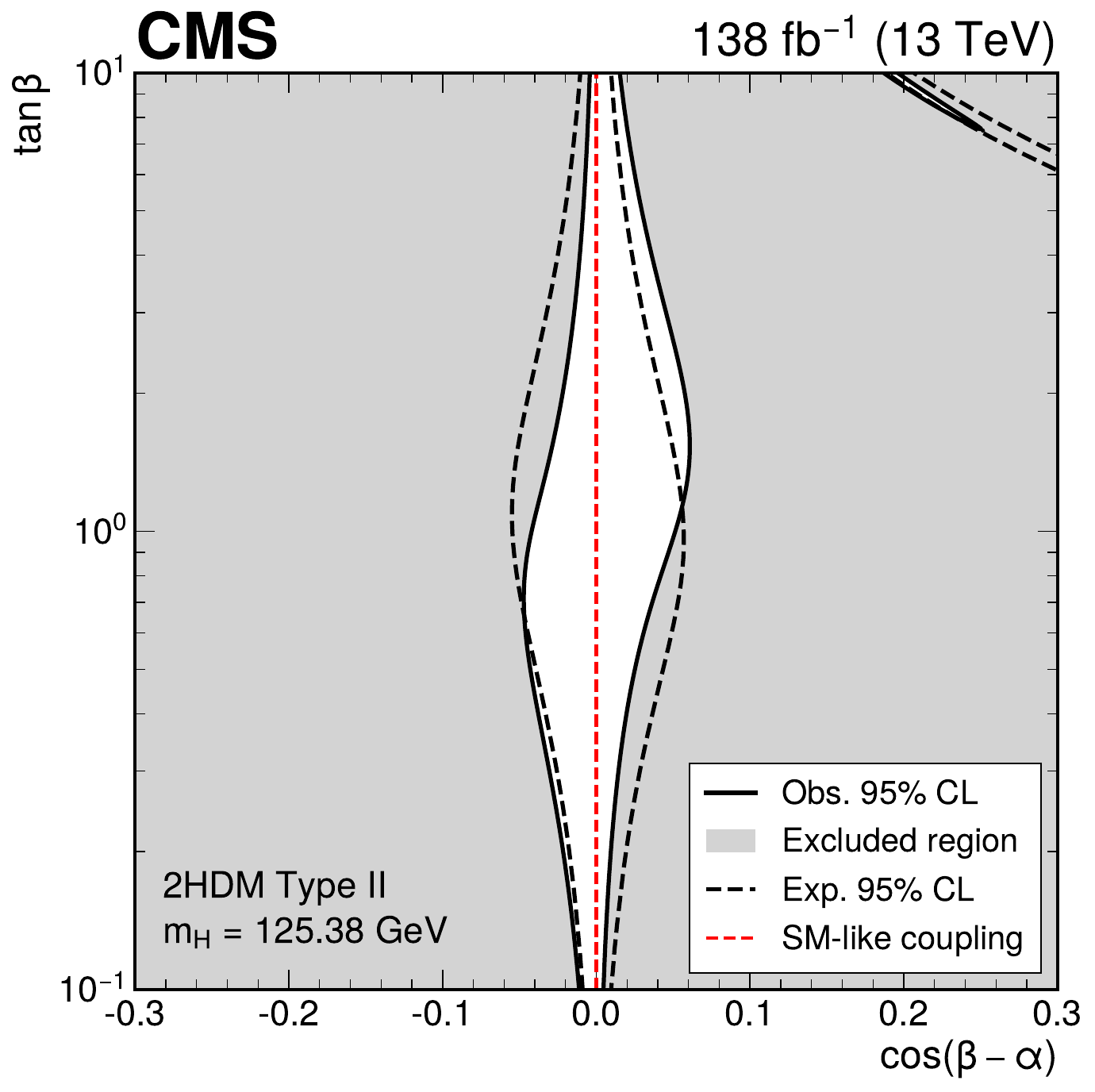}\\[2mm]
\includegraphics[width=0.45\textwidth]{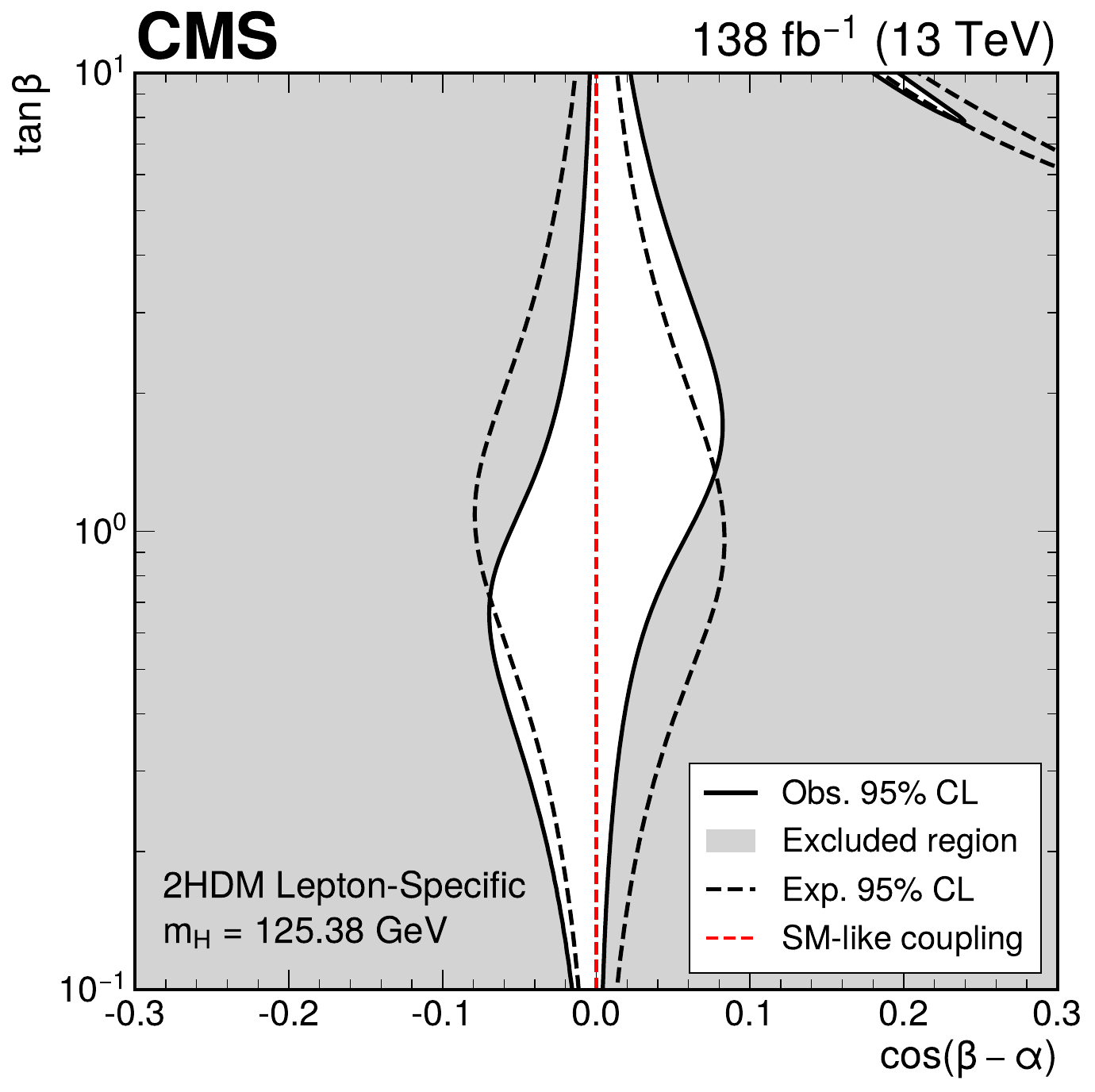}\hspace*{4mm}
\includegraphics[width=0.45\textwidth]{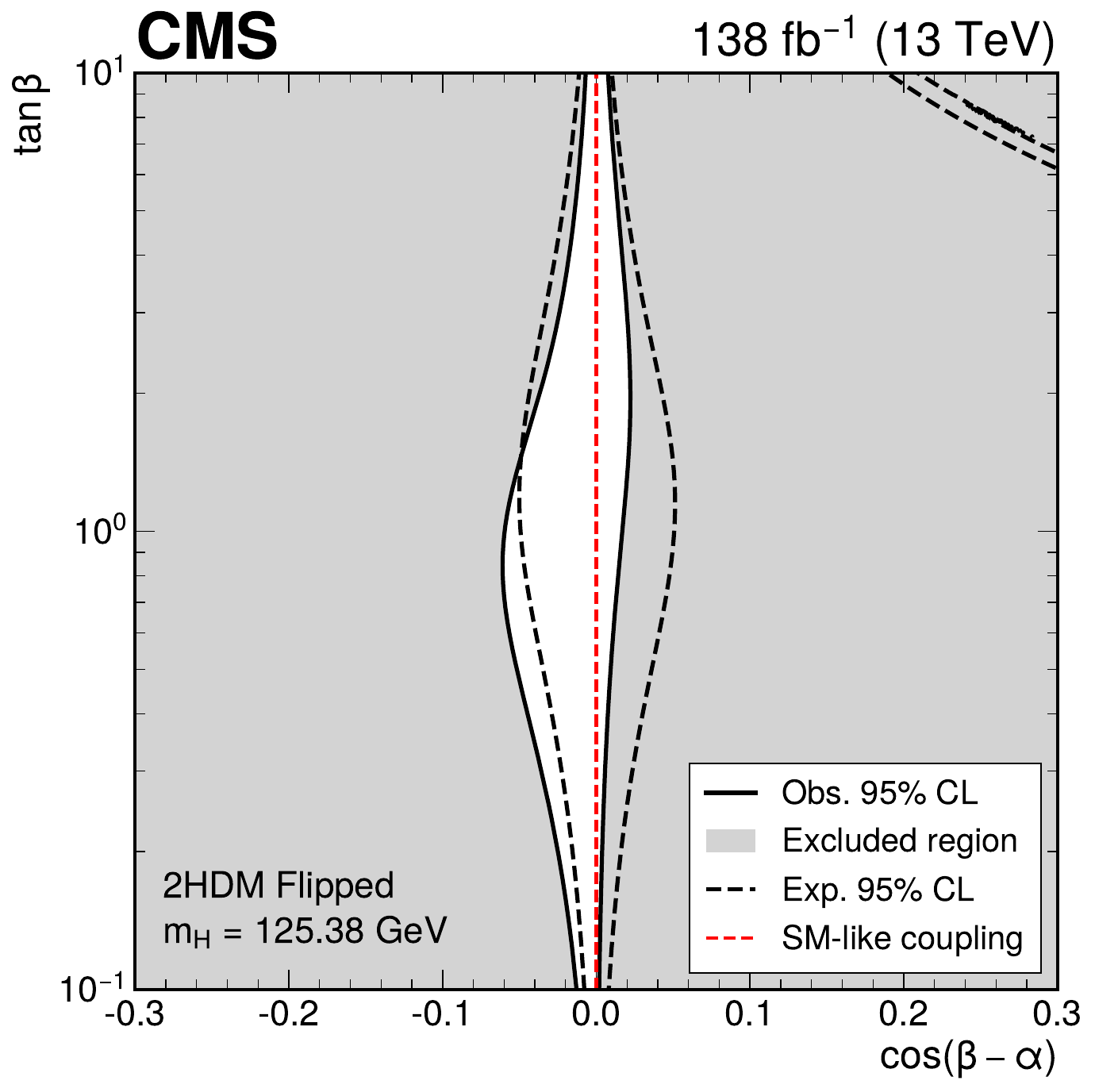}
\vspace*{-1mm}
\caption{Constraints in the $[\cos(\beta-\alpha),\tan\beta]$ plane for the Type I (upper left), Type II (upper right), lepton--specific (lower left) and flipped (lower right) 2HDMs, from the CMS combination of the Higgs measurements with the full Run~II data; the gray regions are excluded at 95\% CL~\cite{CMScomb2026}.}
\label{fig:CMS2HDMcoupl}
\vspace*{-4mm}
\end{figure}

The constraints from the signal strengths of the $h$ boson have been considerably strengthened with the full Run~II data. As discussed in chapter~1, the $h$ coupling modifiers are now measured with a precision of a few percent for the gauge bosons and of 5--10\% for the third generation fermions. In the 2HDM, this translates into stronger constraints on $\kappa_V=\sin(\beta-\alpha)$ and the fermion couplings depend on $\tan\beta$ and $\cos(\beta-\alpha)$ in a way that is specific to each mode type, see Table~\ref{table:2hdm_type}. The constraints obtained by the CMS collaboration in the plane $[\cos(\beta-\alpha),\tan\beta]$ for the four types of 2HDMs are shown in Fig.~\ref{fig:CMS2HDMcoupl}~\cite{CMScomb2026}. In all cases, the allowed region is confined close to the alignment limit, $\cos(\beta-\alpha)=0$, with $|\cos(\beta-\alpha)|$ constrained to be below about 0.1 for most values of $\tan\beta$; only in the Type I model, in which all fermion couplings are suppressed by $1/\tan\beta$ and become SM--like at large $\tan\beta$, larger deviations remain allowed. The ``wrong--sign'' Yukawa coupling regions appear as narrow bands away from the alignment limit in the Type II and flipped models, and are now strongly constrained.

\begin{figure}[!h]
\vspace*{-.4mm}
\begin{center}
\subfloat{\includegraphics[width=0.47\linewidth]{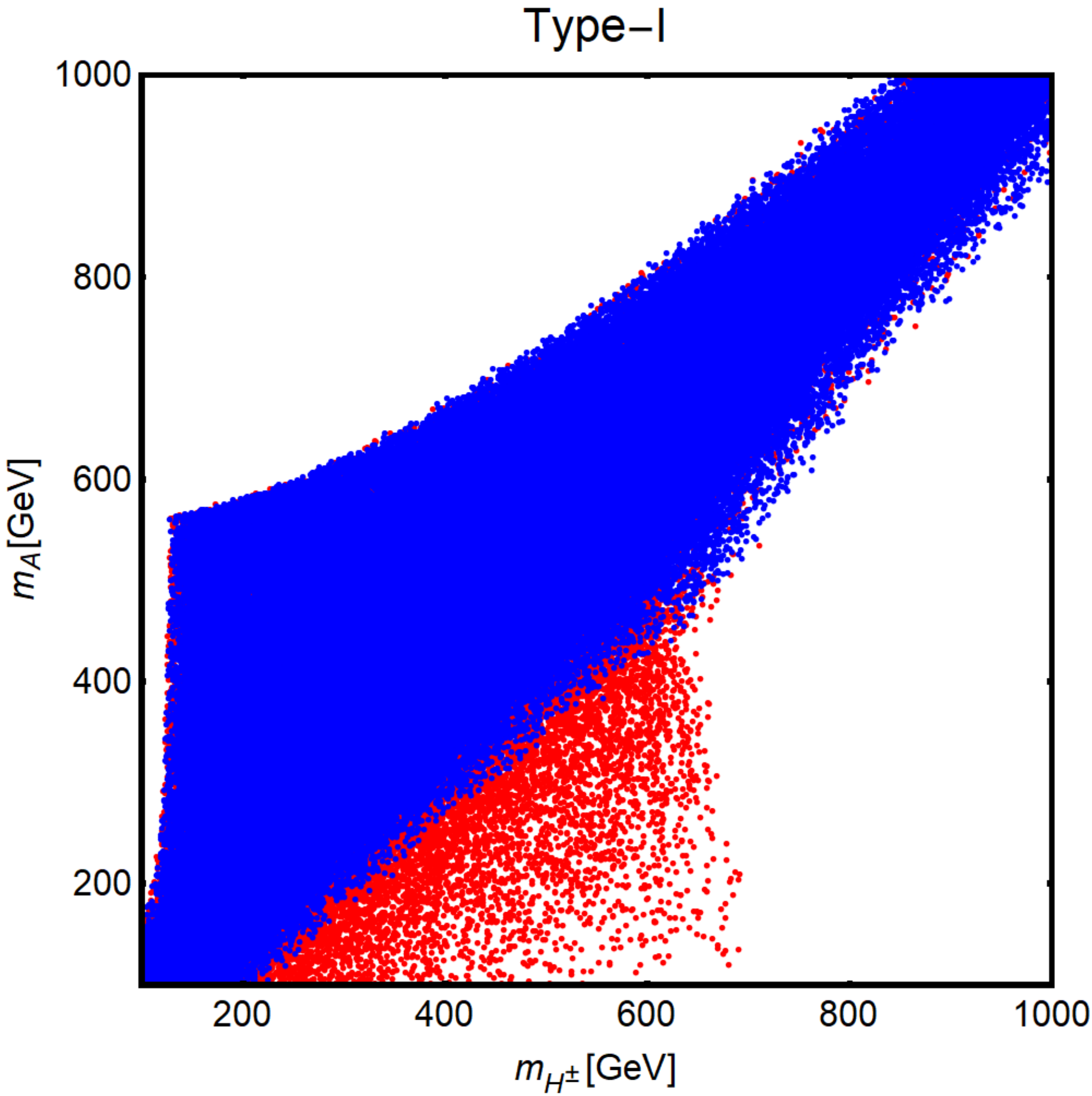}}~
\subfloat{\includegraphics[width=0.47\linewidth]{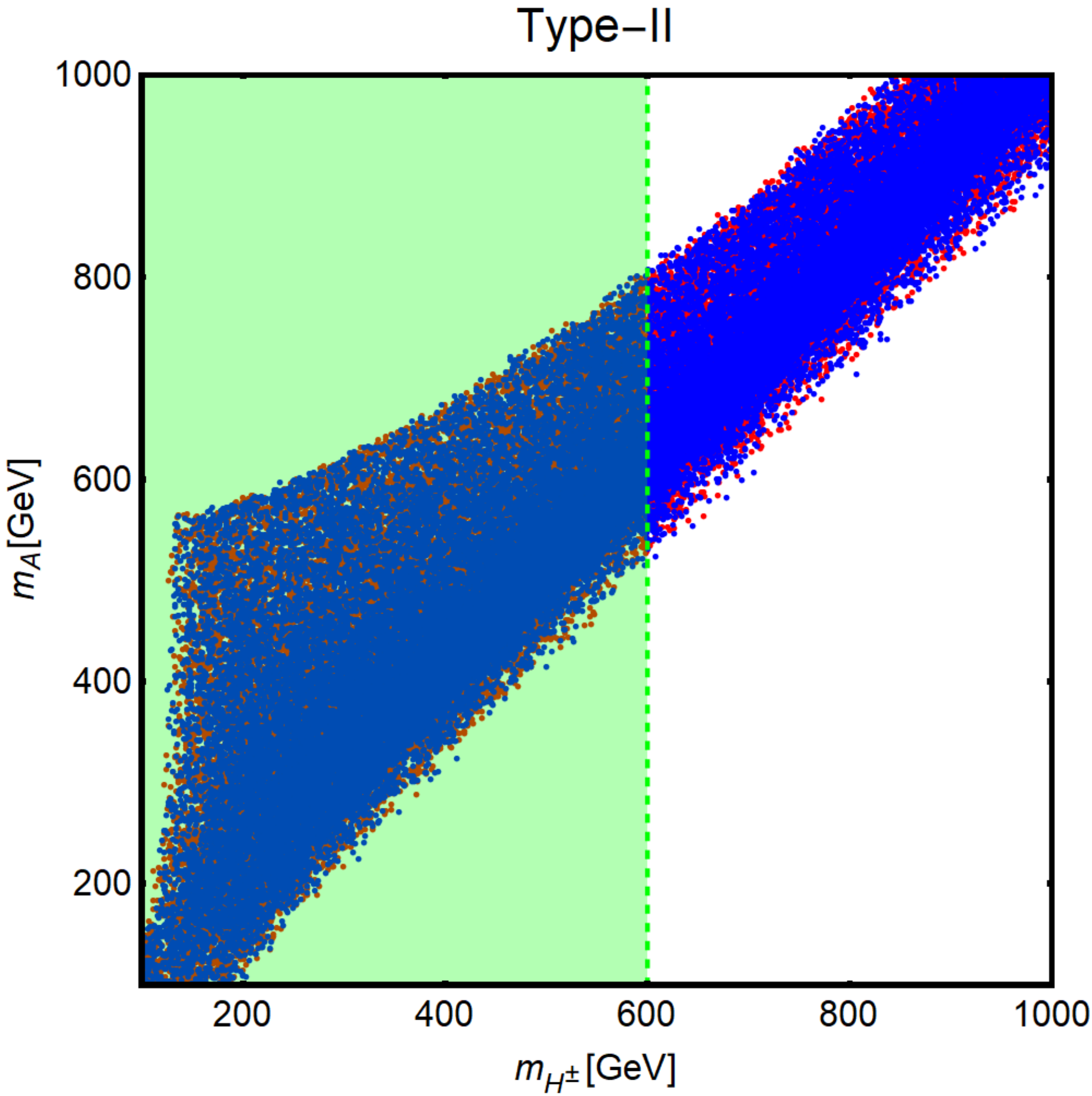}}
\end{center}
\vspace*{-5mm}
\caption{Model points in the $[M_H^{\pm},M_A]$ plane allowed by constraints on the quartic couplings, electroweak precision data and the $h$ signal strengths. The red points are generated with freely varying $\beta$ and $\alpha$ and the blue ones by setting $\beta-\alpha={\pi}/{2}$; the green regions are excluded by flavor constraints; from Ref.~\cite{Arcadi:2022lpp}.}
\label{fig:flavor_2HDM0}
\vspace*{-1mm}
\end{figure}

The masses of the extra Higgs bosons are constrained also by the electroweak precision observables. Taking the three masses $M_H,M_A,M_{H^\pm}$ as well as the two angles  $\alpha,\beta$ as input parameters, one can use the analysis and functions provided in~Ref.~\cite{Branco:2011iw} to determine the various contributions to the radiative corrections to electroweak observables in the $S,T,U$  oblique parameter formalism of Peskin and Takeuchi \cite{Peskin:1991sw}. Such an analysis has been performed again in Ref.~\cite{Arcadi:2022lpp} and 
the excluded regions of the Type I and Type II models have been determined via a $\chi^2$ fit of the parameters, with the precision data and the correlation matrix given in Ref.~\cite{LHC-SUSY}.  The results are shown in Fig.~\ref{fig:flavor_2HDM0} in the $[M_H^{\pm},M_A]$ plane and the regions allowed by the constraints on the quartic couplings, the electroweak precision data and the $h$ boson signal strengths are delineated in two cases: when $\beta$ and $\alpha$ are taken to be free parameters and in the case 
where one assume the alignment limit $\beta-\alpha={\pi}/{2}$. As can be seen, the data favor some  degeneracy of the masses $M_H^{\pm}$ and $M_A$. In fact, because a significant mass splitting between the heavy 2HDM Higgs states $H,A$ and $H^\pm$ can generate  contributions to the  $T$  parameter (which is equivalent to $\Delta \rho$) that are quadratic in the Higgs masses, on should approximately have $M_H \! \approx\!  M_{H^\pm}, M_A \! \approx\!  M_{H^\pm}$ or $M_H \approx  M_A \approx  M_{H^\pm} =M$. The latter is the assumption that is often done in order to simply the phenomenological analyses.   The option  $M_H \! \approx\!  M_{H^\pm} \ll M_A$ will be discussed in chapter 4.

Finally, one has to take into account constraints from flavor physics. While the
four considered models, namely Type I, Type II, leptons specific and flipped
2HDM are free from tree--level FCNCs by construction, these are nevertheless
induced at the loop level. The strongest constraints come from processes
described at the fundamental level by $b \to s$ transitions whose rates are
mostly sensitive to the parameters $M_{H^{\pm}}$ and $\tan \beta$. The Type II
and the flipped models are the most affected ones and a lower bound associated
with the $B\rightarrow X_s \gamma$ process~\cite{Amhis:2016xyh} leads to
$M_{H^{\pm}}> 600\,\mbox{GeV}$ irrespective of $\tan\beta$
\cite{Misiak:2017bgg}. Additional constraints also come from $B$--meson decay
processes such as $B_s \rightarrow \mu^+ \mu^-$ and $B \rightarrow K \mu^+
\mu^-$~\cite{Arnan:2017lxi}. In the Type I and lepton specific scenarios, the 
$tbH^\pm$ coupling is not enhanced at moderate to high $\tan\beta$ so that flavor
 constraints are less effective.

\begin{figure}[!h]
\vspace*{-.4mm}
\mbox{\hspace*{-4mm}
\subfloat{\includegraphics[width=1.02\linewidth]{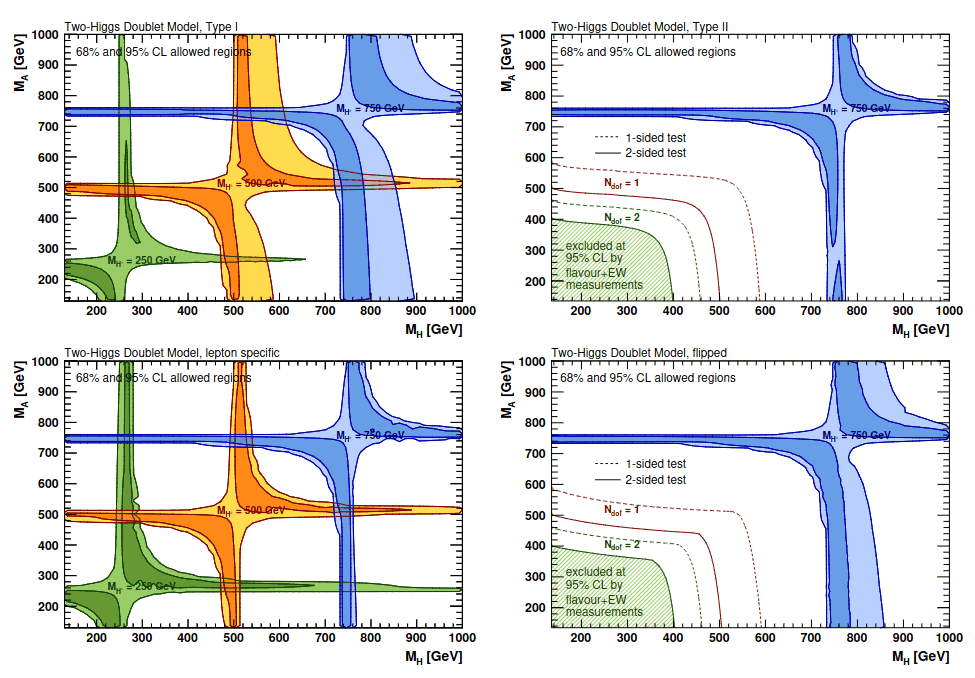}}
}
\vspace*{-1mm}
\caption{2HDM fits when combining constraints from the SM-like Higgs couplings, 
flavor observables, muon anomalous magnetic moment, and electroweak precision data. Shown are the allowed 68\% and 95\%CL regions in the $[M_A, M_H]$ plane for fixed benchmark values of $M_{H^\pm}$ and for the four configurations for the Yukawa couplings; from Ref.~\cite{Haller:2018nnx}.}
\label{fig:2HDM_Gfitter}
\vspace*{-2mm}
\end{figure}


A comprehensive discussion  of all these constraints has been performed by the Gfitter group \cite{Haller:2018nnx,Bechtle:2008jh,Eriksson:2009ws,Bechtle:2011sb,Bechtle:2013wla,Bechtle:2013xfa,Bechtle:2014ewa,Bechtle:2015pma,Bechtle:2020pkv,Bechtle:2020uwn}  and an example of their results is shown in Fig.~\ref{fig:2HDM_Gfitter} where the combined 
constraints from the Higgs, flavor and electroweak observables are shown in the plane $[M_A, M_H]$ for fixed values of the mass $M_{H^\pm}$ and for the four types of scenarios for the Yukawa couplings. A few basic 
conclusions can be taken from all these analyses. 

-- The alignment limit $\beta\!-\! \alpha \!= \!\frac{\pi} {2}$, is always favored except in the Type I case where  $\cos(\beta\!-\!\alpha)$ values, up to --0.3, are allowed at intermediate $\tan\beta$, 
$3 \lsim \tan\beta \lsim 8$. Elsewhere, one should have $|\cos^2(\beta\!-\!\alpha)| \! \lsim \! 10^{-2}$ and even less at  small or large $\tan\beta$ values.

-- The Higgs mass degeneracy $M_H \approx  M_A \approx  M_{H^\pm} =M$ is in general favored by high precision data. It can be lifted only in the Type I model as a consequence of the less severe constraints on 
$\cos(\beta-\alpha)$. There are however, exceptions as we will see in chapter 4. 

-- In the models in which the heavy Higgs couplings are enhanced by $\tan\beta$, i.e. Type II and the flipped scenarios, the charged Higgs should be rather heavy, $M_{H^{\pm}} \gsim 600 \,\mbox{GeV}$. In fact, this constraint is also effective in parts of the Type I and lepton-specific scenarios.  

-- In general, the Type I and lepton-specific scenarios on the one hand and Type II and flipped ones on the other, which differ only by the lepton Yukawa coupling, give comparable results; in most cases, it is thus sufficient to discuss the Type I and II scenarios.

\subsubsection{Decays and production of the heavier Higgs bosons}
\label{sec:3.2.2}

We come now to the collider phenomenology of the 2HDM scalars and, in particular, to that of the heavier states, since the lightest $h$ boson, which we always identify with the one observed at the LHC, behaves essentially like the SM Higgs boson discussed at length in chapter~1~\cite{Branco:2011iw,Robens:2025BSM}. As discussed above, the model is tightly constrained by present data even before direct searches are considered, and only some areas of its parameter space are allowed. To evade these constraints in the simplest way, we thus work in the scenario in which the alignment limit $\alpha=\beta- \frac\pi2$ is effective, making the $h$ boson automatically SM--like,  and with a near mass degeneracy for the $H,A,H^\pm$ states. In fact, since in most cases the previous constraints require the additional Higgs states to be heavy, we will restrict ourselves to the mass range $M_H \approx M_A \approx M_{H^\pm} \gsim\, $ a few  100 GeV.  Note that for perturbation theory to hold, we restrict ourselves to values of $\tan\beta$ that allow a not large top and bottom quark Yukawa
 coupling, namely $\frac13 \lsim \tan\beta \lsim 60$. In the lepton--specific model where, at high $\tan\beta$, both the top and bottom quark couplings are suppressed while the $\tau$ couplings are enhanced, one can even consider $\tan\beta$ values up to 100.  
 
 Let us now briefly summarize the phenomenology in the various scenarios. 

\begin{figure}[!h]
\vspace*{-2mm}
\centering
\includegraphics[width=0.49\textwidth]{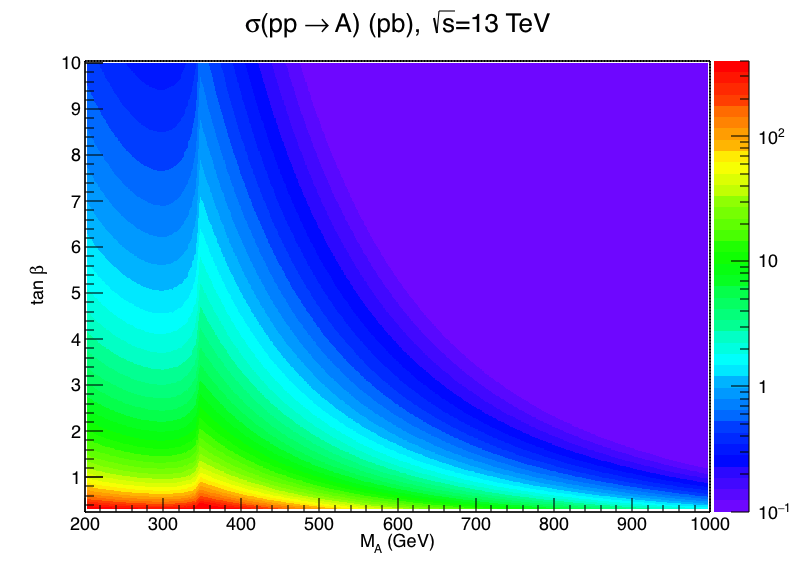}\hspace*{1mm}
\includegraphics[width=0.49\textwidth]{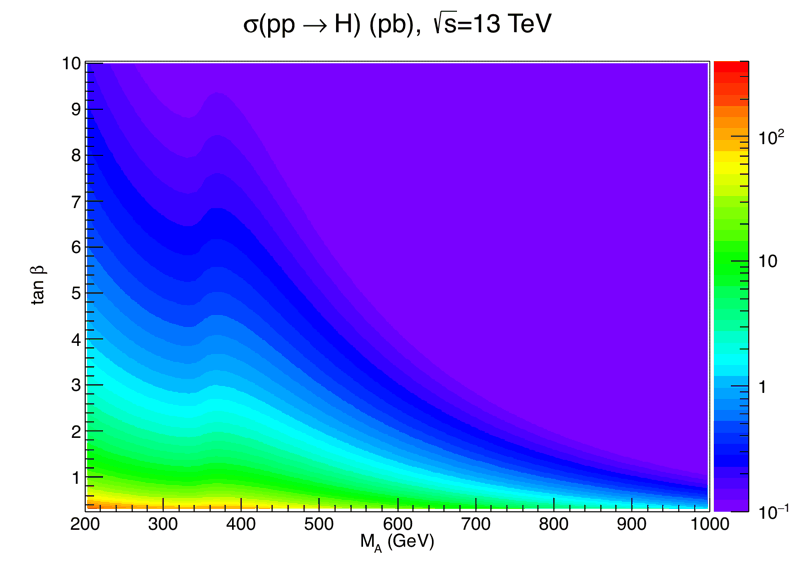}\\[1mm]
\includegraphics[width=0.49\textwidth]{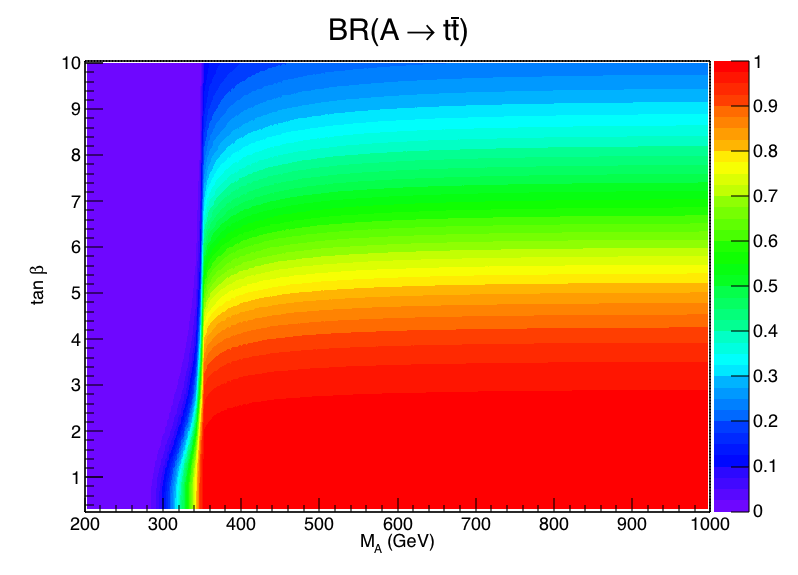}\hspace*{1mm}
\includegraphics[width=0.49\textwidth]{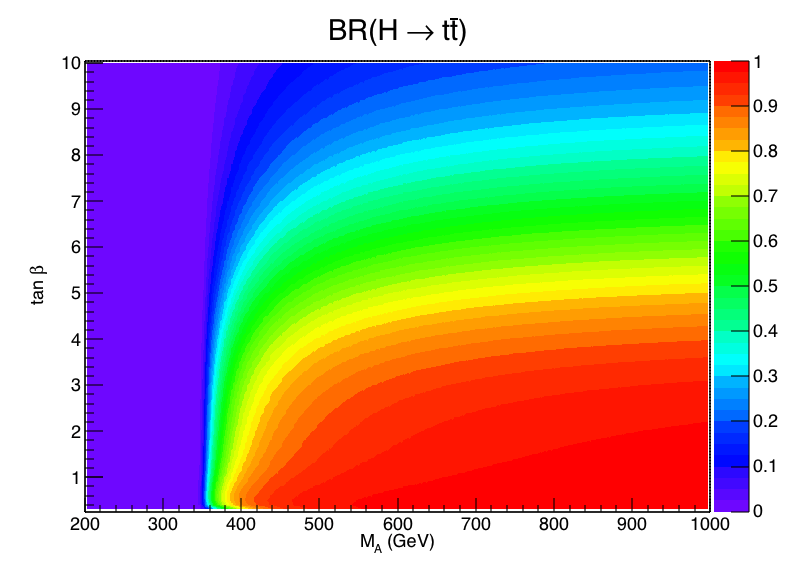}\\[1mm]
\includegraphics[width=0.49\textwidth]{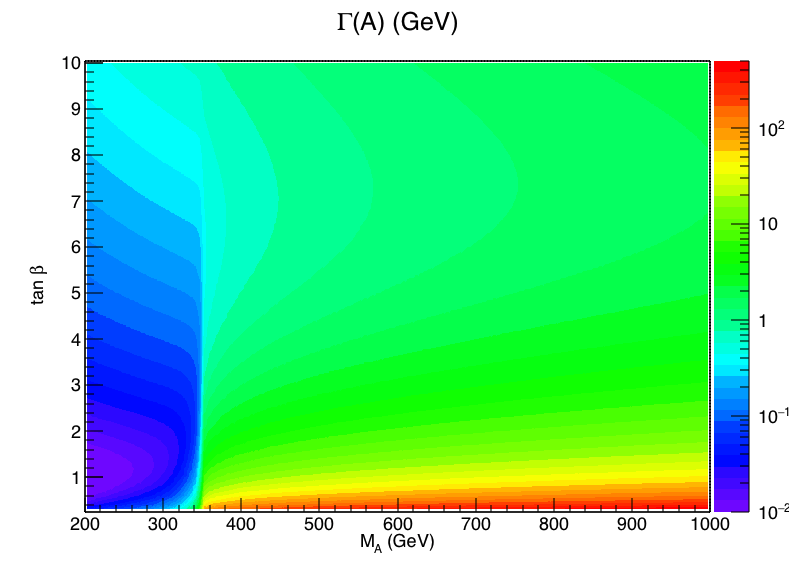}\hspace*{1mm}
\includegraphics[width=0.49\textwidth]{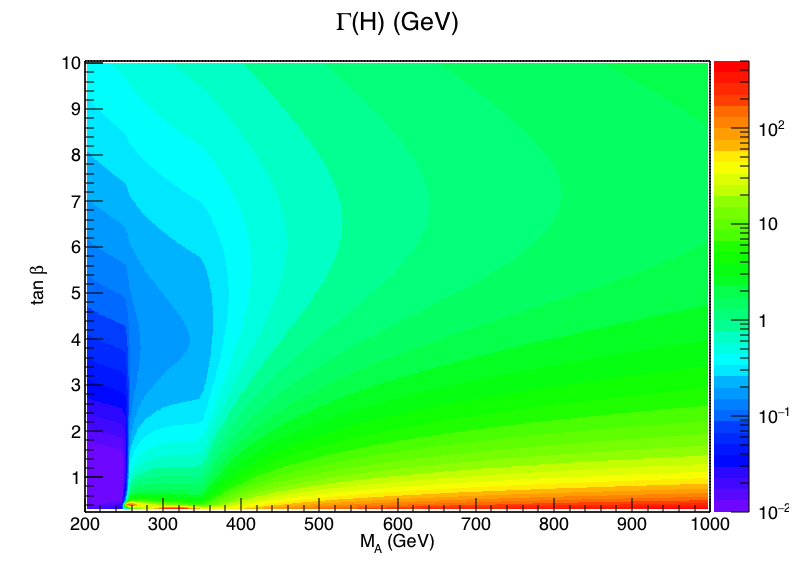}
\vspace*{-5mm}
\caption{The $gg\to\Phi$ production cross sections at the LHC with $\sqrt s=13$ TeV (top), the $\Phi\to t\bar t$ branching ratios (middle) and the total decay widths (bottom) of the CP--odd $A$ (left) and CP--even $H$ (right) bosons in the $[M_A,\tb]$ plane of the Type II 2HDM in the alignment limit with $M_H=M_A$; from Ref.~\cite{Djouadi:2019cbm}.}
\label{fig:2HDM-rates-plane}
\vspace*{-5mm}
\end{figure}

As an illustration, Fig.~\ref{fig:2HDM-rates-plane} shows, for the Type II 2HDM in the alignment limit with $M_H=M_A$, the $gg\to A$ and $gg\to H$ cross sections at the LHC with $\sqrt s=13$ TeV, the branching ratios for the decays into top quark pairs and the total decay widths of the two states in the $[M_A,\tb]$ plane~\cite{Djouadi:2019cbm}. Above the $t\bar t$ threshold and for $\tb\lsim3$, the two states decay almost exclusively into top quark pairs and their total widths reach several percent of their masses for $\tb\approx1$, which makes the interference with the QCD background important, as will be discussed later.

\underline{The Type II scenario.} 

The phenomenology of the Type II model, assuming the previous simplified scenario for the Higgs masses and mixing angle, is then almost exactly the same as that of the MSSM Higgs sector discussed in the previous chapter. Indeed, the alignment limit of the 2HDM, together with the assumption of Higgs mass degeneracy, is very similar to the decoupling limit of the MSSM which is effective for Higgs masses above a few hundred GeV, even at values of $\tan\beta$ close to unity (this limit is effective as soon as $M_A \gsim 150$ GeV for $\tan\beta \gsim 5)$.  The entire  discussion of the decay modes and the production cross sections of the MSSM Higgs bosons holds in this Type II scenario. 

\begin{figure}[!h]
\centering
\begin{minipage}[c]{0.65\textwidth}\centering\includegraphics[width=\textwidth]{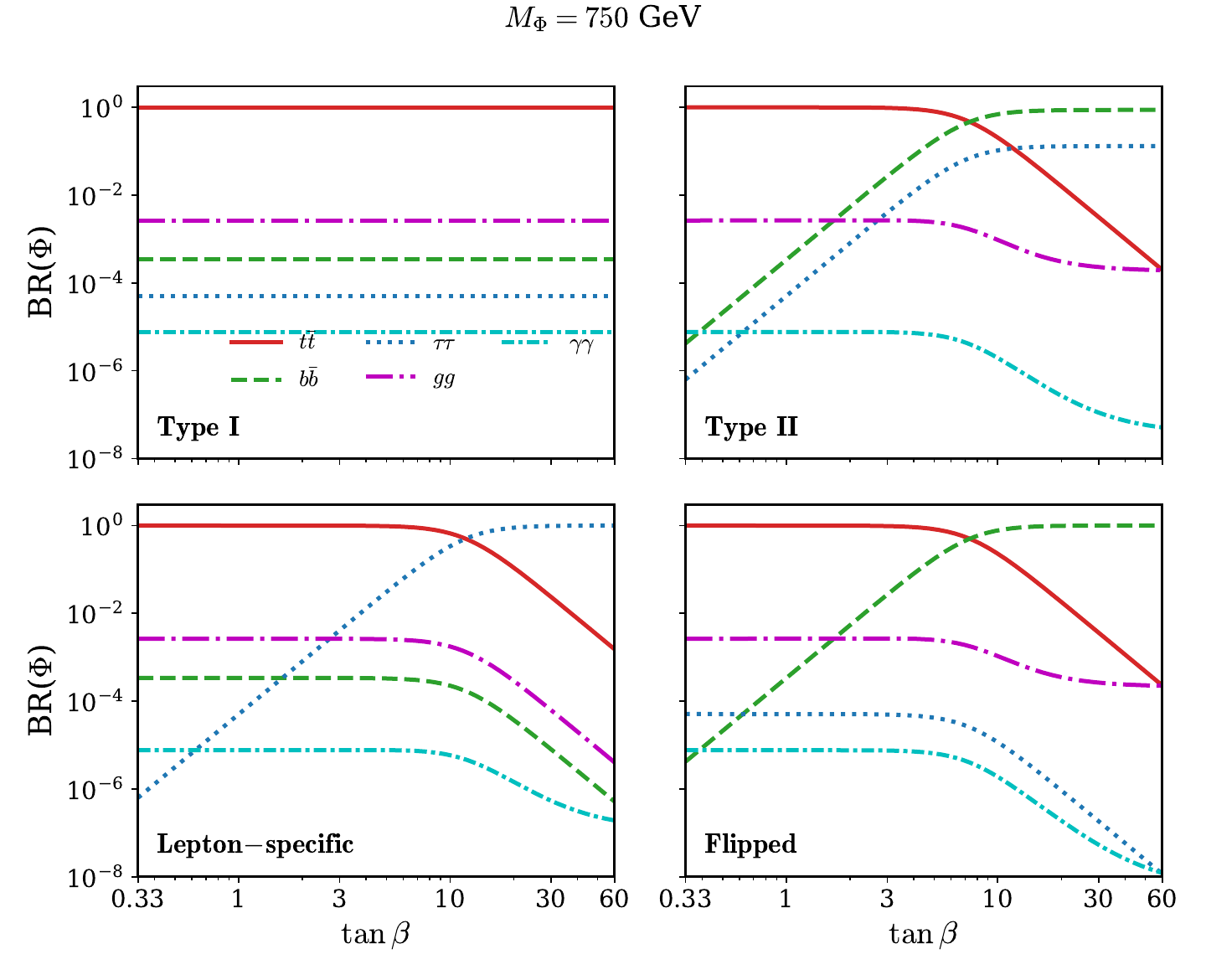}\end{minipage}\hspace*{-3mm}
\begin{minipage}[c]{0.375\textwidth}\centering\includegraphics[width=\textwidth]{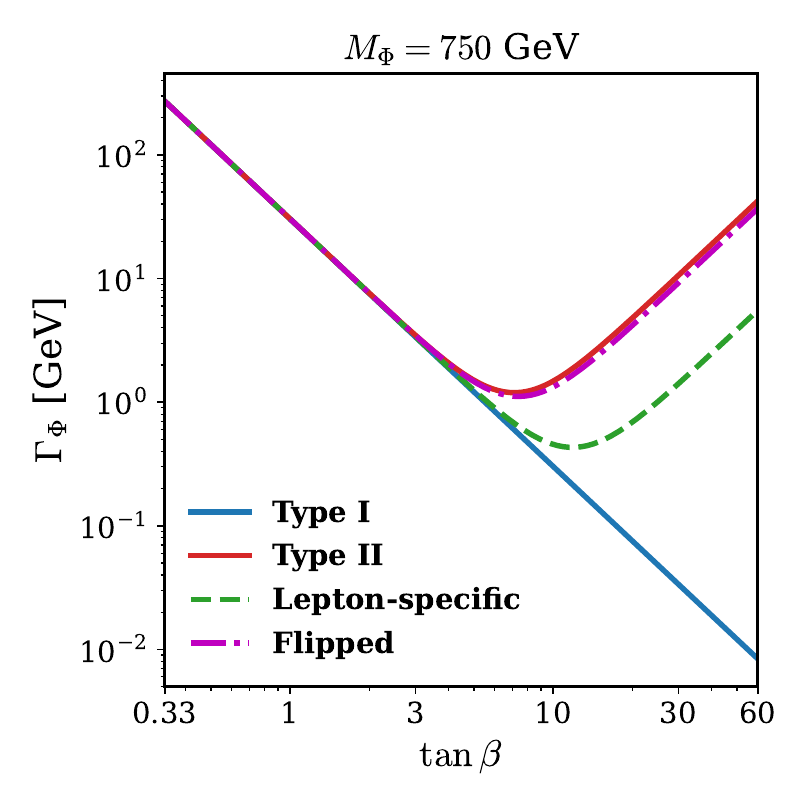}\end{minipage}
\vspace*{-3mm}
\caption{The branching ratios of $\Phi = H/A$ into various final states for $M_\Phi=750$ GeV as functions of $\tb$ in the four 2HDM types in the alignment limit (left), and the corresponding total widths in GeV (right). The partial widths are normalized to those of the Type II scenario at $\tb=1$, where the four types coincide.}
\label{Fig:BR-phi}
\vspace*{-3mm}
\end{figure}

As an example, we show in the left--hand side of Fig.~\ref{Fig:BR-phi} the decay branching ratios of the  neutral $\Phi=H,A$ bosons into the various possible final states, as a function of $\tb$ and for the common mass value  $M_\Phi=M_H=M_A=750$ GeV; the alignment limit is assumed. In the right--hand side, we display as a function of $\tb$ the total decay width  of the two states which grows like $M_\Phi$ and $(m_t/\tb)^2$ or $(\bar m_b \tb)^2$. It is large at low and high $\tb$ values, $\Gamma_\Phi \! \approx \! 30$ GeV for $\tb \approx 1$ and $\Gamma_\Phi \! \approx \! 40$ GeV for $\tb \approx 60$, and it is minimal, $\Gamma_\Phi \approx 1$ GeV, at the intermediate value $\tb \approx \sqrt{m_t / \bar m_b} \approx 7$--8, with $\bar m_b \approx 3$ GeV the running $b$--quark mass at the scale $M_\Phi$. 

The corresponding results for the other three types, Type I, lepton--specific and flipped, are also shown in Fig.~\ref{Fig:BR-phi}; they are obtained from the Type II partial widths at $\tb=1$, where all types coincide, by rescaling them with the appropriate couplings, the top and bottom quark loop contributions to the $gg$ and $\gamma\gamma$ decays being rescaled separately. In Type I, all fermion couplings scale like $\cot\beta$, so that the branching ratios are independent of $\tb$ and the $t\bar t$ decay is always dominant, while the total width decreases like $1/\tan^2\beta$, from 30 GeV at $\tb=1$ to less than 0.01 GeV at $\tb=60$. In the flipped case, the pattern is similar to that of Type II for the decays into quarks, the $b\bar b$ decay becoming dominant for $\tb\gsim7$, but the $\tau\tau$ branching ratio decreases with $\tb$. In the lepton--specific case, the $\tau\tau$ decay overtakes the $t\bar t$ mode only for $\tb\gsim12$, where the total width is minimal, about 0.4 GeV, and it reaches only about 6 GeV at $\tb=60$, compared to 40 GeV in Type II.

\begin{figure}[!h]
\vspace*{-.45mm}
\centerline{\includegraphics[width=0.48\textwidth]{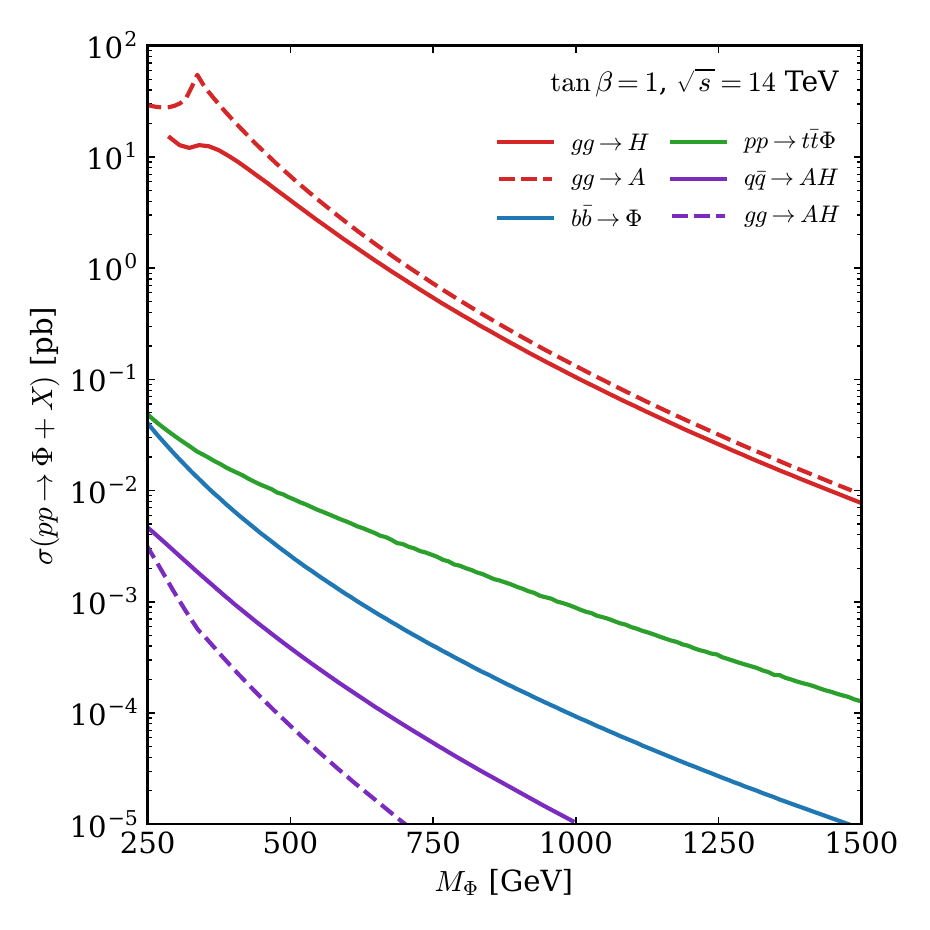}~
           \includegraphics[width=0.48\textwidth]{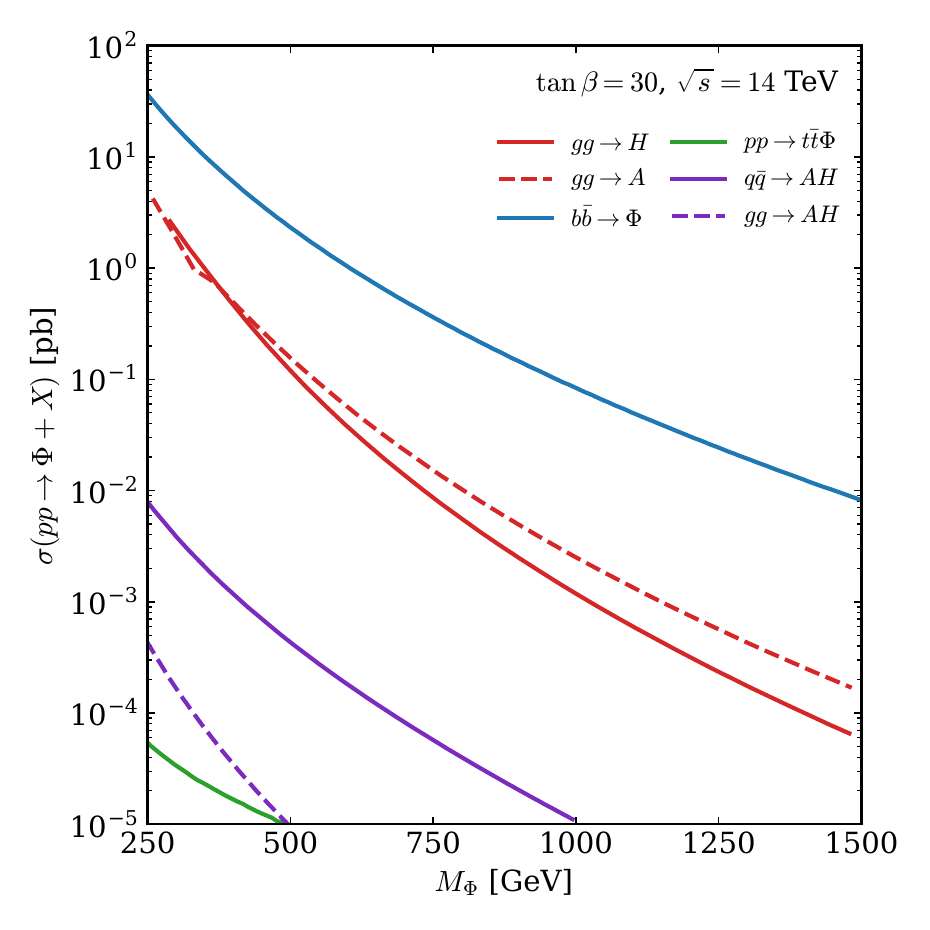}}
\vspace*{-.135cm}
\caption{The production cross sections of the neutral $\Phi = H,A$ Higgs bosons at the LHC with $\sqrt s=14$ TeV as a function of their masses, $M_H=M_A$, in the alignment limit, in the main channels $gg\to \Phi$, $b\bar b \to \Phi$, $pp \to t\bar t \Phi$ and in pair production, $q\bar q \to HA$ and $gg\to HA$. The  Type II 2HDM scenario is assumed with $\tan\beta=1$ (left) and $\tan\beta=30$ (right).}
\label{Fig:Type-II-XS-phi}
\vspace*{-4mm}
\end{figure}

The production cross sections in the Type II scenario are the same as in the MSSM in the decoupling limit discussed in the previous chapter~\cite{YR4}. One can thus ignore the processes in which $h$ is involved (except of course its single production) and those in which $H$ couples to gauge bosons. This leaves the gluon fusion processes $gg\to H, A$, the associated production with bottom and top quarks and $HA$ pair production in $q\bar q$ annihilation at tree level and in the loop--induced $gg$ fusion process. For convenience, the cross sections of these processes are summarized in Fig.~\ref{Fig:Type-II-XS-phi} as a function of the Higgs mass, $M_H\!=\!M_A$, in the alignment limit of the Type II 2HDM and for two values of $\tan\beta$, 1 (left) and 30 (right). 

\begin{figure}[!h]
\vspace{-.1mm}
\centering
\vspace{-2mm}
\includegraphics[width=0.65\textwidth]{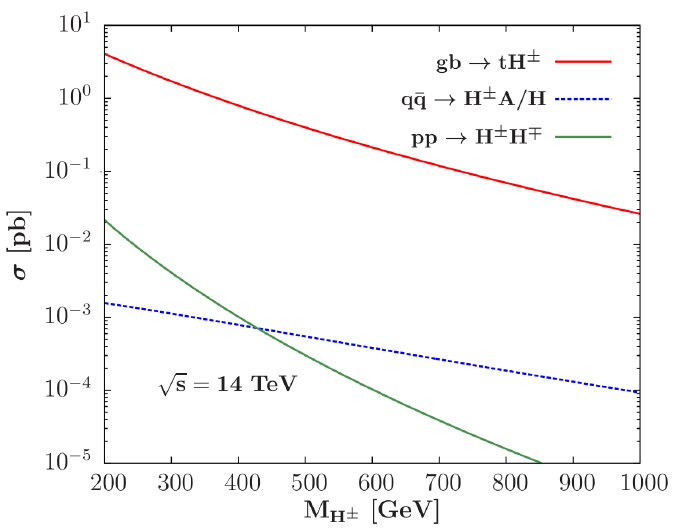}
\caption{The cross sections for the production of the charged Higgs boson at $\sqrt s\!=14$ TeV as a function of its mass for $\tan\beta \!=\!1$ in channels not suppressed by mixing~\cite{Djouadi:2016eyy}.}
\label{Fig:H+-pp}
\vspace{-3mm}
\end{figure}

The cross sections for charged Higgs production in the Type II configuration are also the same as in the MSSM. They are summarized in Fig.~\ref{Fig:H+-pp}, where the main channels that are not suppressed by mixing are considered: associated production with top quarks, $gb \to H^- t$; production in association with a neutral Higgs state in $q\bar q$ annihilation at tree level, $q\bar q \to H^\pm A$ and $H^\pm H$; and charged Higgs pair production, $pp \to H^+H^-$. The c.m.\ energy is set to 14 TeV and, for convenience, the value of $\tan\beta$ is fixed to one so that the rates apply in the other scenarios too.

Let us now discuss the main differences in the other flavor configurations of the 2HDM. 

\underline{The flipped scenario.}  

We have mentioned earlier that the flipped scenario has a phenomenology similar to that of Type II, the difference being that the $\tau$ lepton couplings are proportional to $\tan\beta$ in the latter scenario and to $1/\tan\beta$ in the flipped case~\cite{Barger:1989fj,Aoki:2009ha}. For Higgs production at hadron colliders the two models are indeed similar, as the $\tau$ lepton does not play any role in the dominant mechanisms, the situation can be very different for Higgs decays.  

In fact, $H/A \! \to \! \tau^+ \tau^-$ and $H^- \! \to \! \tau \nu$ decays, which play an important role in the detection of the heavy Higgs states at large to moderate values of $\tan\beta$ are no longer effective. 

Already for $\tan\beta \gsim 2$, these channels become suppressed and for $\tan\beta \gsim 10$, the only relevant decays are $H/A \! \to \! b\bar b$ and $H^+ \! \to \! t\bar b$, with branching ratios close to 100\% instead of 90\% in the Type II case. The main production processes are then gluon-fusion through $b$-quark loops and $b\bar b$ fusion and the search channel would be $gg, b\bar b \to H/A \to b \bar b+X$ where $X$ is another $b$-jet. Although it suffers from a large QCD background, the channel is viable as we have seen in the MSSM case. Likewise, the decay $H^-\! \to\! \tau\nu$ which is the main $H^\pm$ detection channel at high $\tan\beta$, will be  strongly suppressed. One would then have to rely again on $gb \to H^+t$ for production (which is the same as in Type II) but on $H^+ \to t\bar b$ for the decay (with a branching ratio increased to 100\%), which is more challenging.  

In turn, at low $\tan\beta$ values, and particularly for $H/A$ states below the $2m_t$ threshold and $H^\pm$ states with a mass below $m_t$, the decays $H/A \to \tau^+ \tau^-$ and $H^- \to \tau \nu$ become the dominant ones, since there are no competing decays to gauge or Higgs bosons. As the Higgs coupling to top quarks are enhanced, the production cross sections increase significantly in the channels $gg\!\to \!H/A$ and $gb \! \to \! tH^-$ while the interesting $\tau$ decay channels are enhanced. Higgs searches are thus more favorable in this regime of the flipped 2HDM scenario.  

\underline{Type I  scenario.} In the Type I scenario, all couplings of the $\Phi=H,A$ states to fermions are inversely  proportional to $\tan\beta$ so that the decay pattern follows more or less that of Type II for $\tan\beta=1$, namely: the $b\bar b$ and $\tau \tau$ decays are dominant for masses below $M_\Phi =350$ GeV, while the $t\bar t$
channel dominates above this mass value. However, slightly below this $2m_t$ threshold the three--body decay with one top quark being off--shell, $\Phi \to \bar t t^* \to \bar tbW$, could be important and might compete with the $b\bar b$ decays, the suppression by phase space being compensated by the large top
Yukawa coupling \cite{Djouadi:1995gv}. 

Note that the total decay width is in general smaller than in Type II and that, for $\tb >3$, the $A,H$ states are very narrow. The pattern in the lepton--specific model also follows the  same one as in Type I  as far as the production mechanism and the decays into $t\bar t$ and $b\bar b$ are concerned, but the  $\Phi \to \tau\tau$
channels do not follow $\Phi \to b\bar b$ anymore.  In fact, one can make these channels either dominant with a branching ratio close to one  at high values of $\tan\beta$ or completely negligible at values of $\tan\beta$ much lower than unity.

An interesting aspect of the Type I scenario is that one can be outside the alignment limit as discussed earlier. In this case, other Higgs decay modes should be considered, particularly for neutral Higgs masses 
below $2m_t$ and charged Higgs ones below $m_t$.  In particular, the $H\to WW,ZZ$ decays for the CP-even,  the $A\to hZ$ decay for the CP-odd and the $ H^\pm \to hW$ decay for the charged Higgs bosons would be relevant below the top kinematical thresholds; for the $ H^\pm \to hW$ channel, though, the $W$ boson has to be off--shell and decay into a pair of massless fermions, but the rate can still be significant when the competing $H^+ \to \tau\nu$ decay is not enhanced. In all these channels, the rates are proportional to $\cos^2(\beta-\alpha)$ which, as can be seen from Fig.~\ref{fig:CMS2HDMcoupl}, can be of the order of 0.1 for $\tan\beta \approx 3$--5. 
 
 Because the Higgs mass degeneracy can also be relaxed in this case, there might be sufficient phase space for Higgs--to--Higgs decays to occur. Channels like $H \to AZ, H^\pm W$,  $A\to HZ, H^\pm W$ or  $H^\pm \to AW, HW$ would become  kinematically accessible and, since they are in the worst case only slightly suppressed by a factor  $\sin^2 (\beta-\alpha) \gsim 0.9$, the rates can be substantial and the branching ratios relevant below the top kinematical thresholds~\cite{Arhrib:2016wpw}. For the $H$ state, the decay $H\to hh$ which features a vanishing rate in the alignment limit, would also occur at substantial rates in the mass range $250~{\rm GeV} \lsim M_H \lsim 350$ GeV. All this situation is reminiscent of the MSSM at low values of $\tan\beta$ and not too large $M_A$ values where the decoupling limit is not yet effective.

\underline{The lepton-specific scenario.}  

It is in fact the least constrained of the four scenarios, in particular at sufficiently high values of $\tan\beta$~\cite{Aoki:2009ha}. Indeed, since both the top and bottom quark Yukawa couplings are inversely proportional to $\tan\beta$, the cross sections of the main production processes are strongly suppressed, $\propto 1/\tan^2 \beta$. As one should be very close to the alignment limit (see Fig.~\ref{fig:CMS2HDMcoupl}, where one should have $\cos^2 (\beta-\alpha) \lsim 10^{-2}$), the processes involving the Higgs  couplings to gauge boson are of no help. However, the decays involving $\tau$ leptons, namely $H/A \to \tau^+ \tau^-$ for the neutral and $H^-\to \tau \nu$ for the charged Higgs bosons will be dominant and would, at least partially, compensate for the small cross section. The branching ratios in these modes reach the 100\% level rapidly: below the $t\bar t$ threshold, as $\Gamma(\Phi\to\tau\tau)/\Gamma(\Phi\to b\bar b)\simeq m_\tau^2\tan^4\beta/(3\bar m_b^2)$, one has ${\rm BR}(\Phi\to\tau\tau)\gsim 95\%$ already for $\tan\beta \gsim 5$, while above this threshold the competition of the $t\bar t$ decays, $\Gamma(\Phi\to t\bar t)/\Gamma(\Phi\to\tau\tau)\simeq 3m_t^2/(m_\tau^2\tan^4\beta)$ up to phase space factors, delays this to $\tan\beta \gsim 20$. For higher values, while the branching ratios stay constant, the cross sections continue to drop, leaving a limited window in which the scenario is advantageous.  


\underline{The $A/H \to \gamma \gamma$ decays and an extended or invisible spectrum}

A final note concerns the $H/A \to \gamma\gamma$ decays. In the alignment limit, the $W$ loop, which dominates in the SM, is absent (it is always the case for the $A$ state), and the photonic decays are generated by the fermion (essentially the top) loops and by the subleading $H^\pm$ loop in the case of  $H$. Above the $t\bar t$ threshold, the top loop cannot compensate for the large $H/A \to t\bar t$ width, and the branching ratios are of order $10^{-5}$ or less in all scenarios. Below this threshold, $M_{H/A} \lsim 350$ GeV, the situation is more favorable at low $\tan\beta$: for $\tan\beta \approx 1$ and $M_\Phi \approx 300$ GeV, a LO estimate gives ${\rm BR}(A\to\gamma\gamma)\approx 3\times10^{-3}$ and ${\rm BR}(H\to\gamma\gamma)\approx 2\times10^{-3}$, comparable to the SM Higgs value, the dominant decays being into $gg$ and $b\bar b$. The four scenarios then differ at higher $\tan\beta$. In Type I, all the fermion couplings scale like $\cot\beta$ and so do all the partial widths, so that the $\gamma\gamma$ branching ratio stays at the $10^{-3}$ level for any $\tan\beta$ below the $t\bar t$ threshold, although the production rates are suppressed by $\cot^2\beta$. In Type II and flipped models, the enhanced $b\bar b$ decays rapidly suppress the $\gamma\gamma$ branching ratio, as do the enhanced $\tau\tau$ decays in the lepton--specific model. The photonic decays are thus potentially relevant only for $M_{H/A} \lsim 2m_t$ and low $\tan\beta$ values, or in Type I models.

  The previous discussion does not take into account the possibility of decays of the heavy Higgs bosons into new particles, for instance invisible ones in models with dark matter. When these channels are kinematically open and the couplings to the new particles are not so small, they can significantly alter the previous
pattern and can even dominate. This could particularly be the case  for 
$M_{\Phi}  \lsim 2m_t$ and small $\tan\beta$ where only the $b\bar b$
and $\tau \tau$ decays are present and the Higgs coupling to these light
fermions is not enhanced. Hence, the possibility of invisible or almost
invisible $H,A$ states  could be  a serious one in these scenarios. The case of an additional spectrum from a dark sector will be discussed later.


\subsubsection{LHC searches and constraints}
\label{sec:2HDM-LHC}

The searches for the heavy Higgs bosons of the 2HDM are performed in the same channels as those of the MSSM, discussed in \S\ref{sec:SUSY-LHC}, and their interpretation in the Type II 2HDM close to the alignment limit is very similar to that in the hMSSM shown there. The ATLAS collaboration has also interpreted its searches in the Type I 2HDM, and CMS has presented interpretations in the Type II and flipped models for some of its searches. We summarize here these results, which illustrate how the constraints depend on the Yukawa structure.

\begin{figure}[!h]
\vspace*{-6mm}
\centerline{
\hspace*{-4mm}
\begin{minipage}[c]{0.55\textwidth}\centering\includegraphics[width=\textwidth]{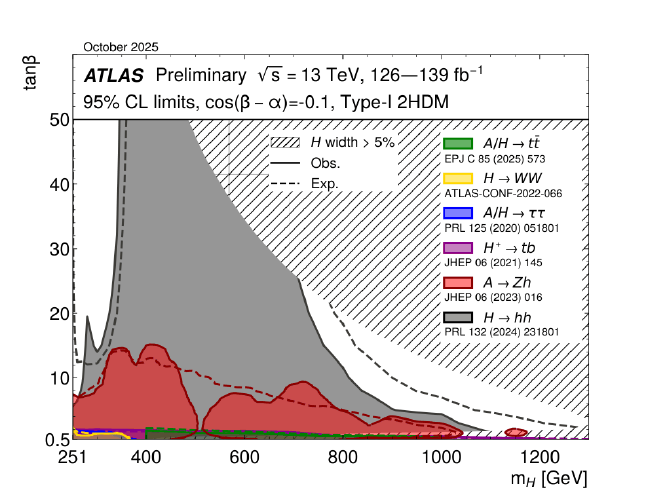}\end{minipage}\hspace*{-8mm}
\begin{minipage}[c]{0.55\textwidth}\centering\includegraphics[width=\textwidth]{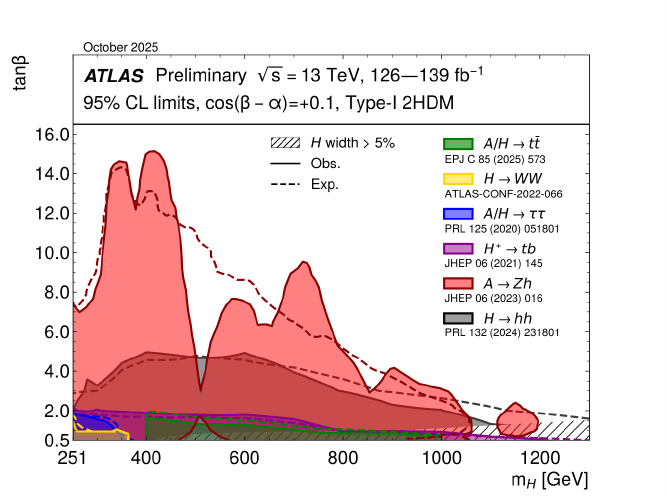}\end{minipage}
}
\vspace*{-2mm}
\caption{Regions of the $[M_H,\tb]$ plane excluded at 95\%CL in the Type I 2HDM by the ATLAS searches for heavy Higgs bosons, for $\cos(\beta-\alpha)=-0.1$ (left) and $+0.1$ (right), with $M_H=M_A=M_{H^\pm}$; the hatched regions correspond to an $\Gamma_H/M_H  \geq 5\%$~\cite{ATL-PHYS-PUB-2025-042}.}
\label{fig:2HDM-typeI}
\vspace*{-3mm}
\end{figure}

\underline{Type I}. The ATLAS summary note~\cite{ATL-PHYS-PUB-2025-042} gives the regions of the $[M_H,\tb]$ plane excluded in the Type I 2HDM for $M_H=M_A=M_{H^\pm}$, $m_{12}^2=M_A^2\sin\beta\cos\beta$ and $\cos(\beta-\alpha)=\pm0.1$ and $\pm0.05$, from the searches for $A/H\to t\bar t$, $H\to WW$, $A/H\to\tau\tau$, $H^\pm\to tb$, $A\to Zh$ and $H\to hh$ with 126--139 fb$^{-1}$ of data; the results for $\cos(\beta-\alpha)=\pm0.1$ are shown in Fig.~\ref{fig:2HDM-typeI}. As all fermion couplings scale like $\cot\beta$, the searches in fermionic final states only exclude the region of low $\tb$ values, $\tb\lsim2$, and the most sensitive channels are those that involve the couplings among the Higgs states and to gauge bosons and that are not suppressed close to the alignment limit. For $\cos(\beta-\alpha)=-0.1$, the $H\to hh$ search excludes a large region extending up to $\tb\approx50$ for $M_H\approx300$--450 GeV and down to $\tb\approx5$ near 900 GeV, and the $A\to Zh$ search excludes $\tb\lsim10$--15 for $M_H$ between 300 and 800 GeV; for $\cos(\beta-\alpha)=+0.1$, the $A\to Zh$ channel dominates and excludes $\tb\lsim10$--16 in the same mass range. The constraints vanish in the exact alignment limit for these channels, and the regions in which the $H$ width exceeds 5\% of its mass, where the narrow--width approximation used in the searches is not valid, are indicated. 

Light charged Higgs bosons, $M_{H^\pm}<m_t$, are also allowed in Type I, as the constraints from $B$ physics are weak at large $\tb$, and they are searched for in top quark decays, $t\to H^+b$, with $H^+\to\tau\nu$, $c\bar s$ and $c\bar b$~\cite{Akeroyd:2016ymd}; as the charged Higgs couplings to fermions are proportional to $\cot\beta$, these searches exclude the low $\tb$ region, the $H^\pm\to\tau\nu$ channel being the most sensitive one: it excludes $\tb\lsim20$--25 for $M_{H^\pm}\approx80$--130 GeV and $\tb\lsim5$ at 160 GeV, while the $c\bar s$ and $c\bar b$ channels exclude $\tb\lsim 4$--9 and $\tb\lsim2$--4, respectively, and flavor physics excludes $\tb\lsim 1.5$~\cite{ATL-PHYS-PUB-2025-042}.

\noindent \underline{Lepton--specific}. In the lepton--specific model, the quark couplings scale like $\cot\beta$ as in Type I, so that the production rates are suppressed at large $\tb$, while the heavy states decay into $\tau$ pairs; the constraints are thus mostly those of Type I at low $\tb$, the model remaining the least constrained one at intermediate and high $\tb$ values.

\begin{figure}[!h]
\centering
\begin{minipage}[c]{0.52\textwidth}\centering\includegraphics[width=\textwidth]{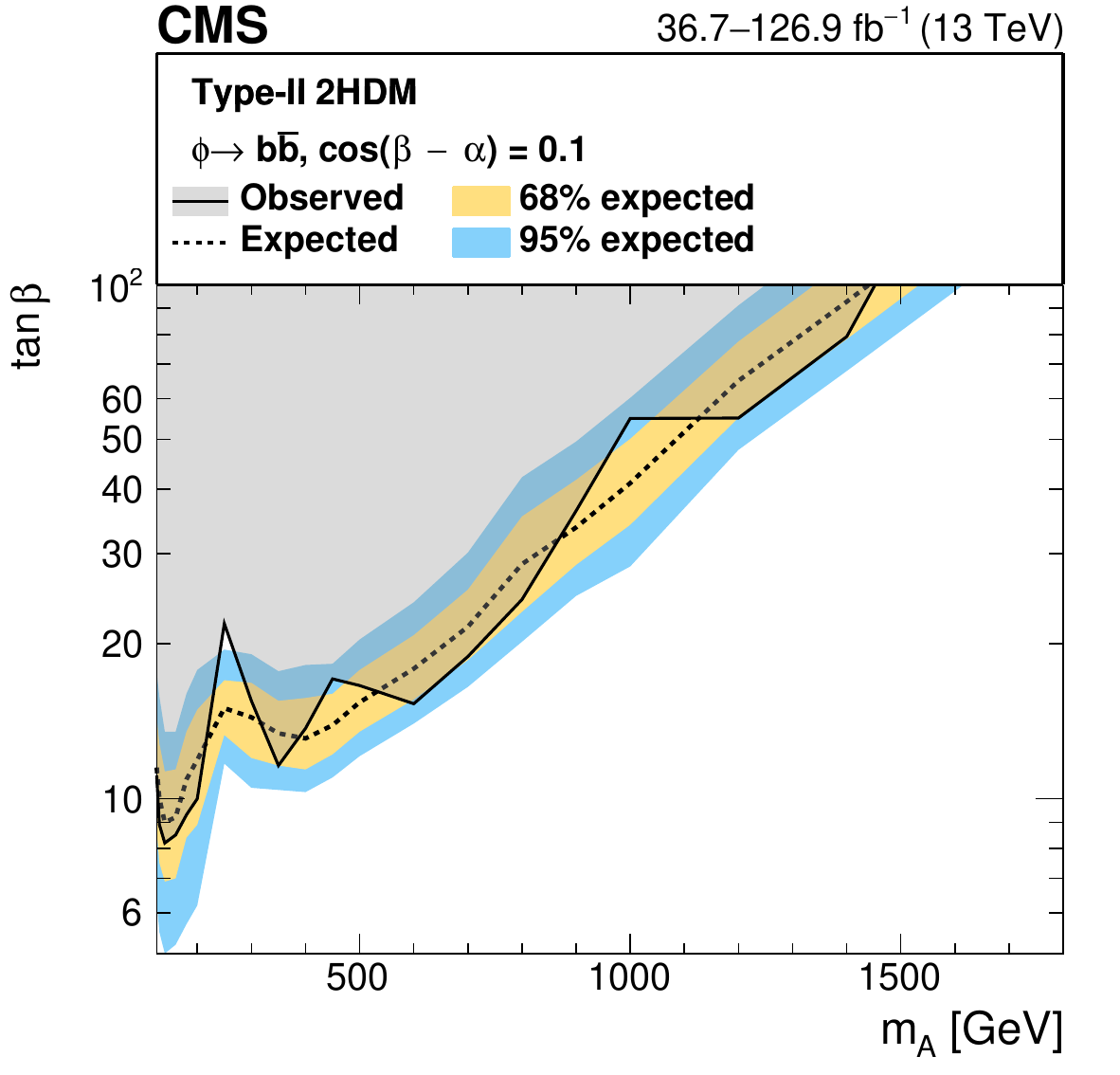}\end{minipage}\hspace*{-5mm}
\begin{minipage}[c]{0.52\textwidth}\centering\includegraphics[width=\textwidth]{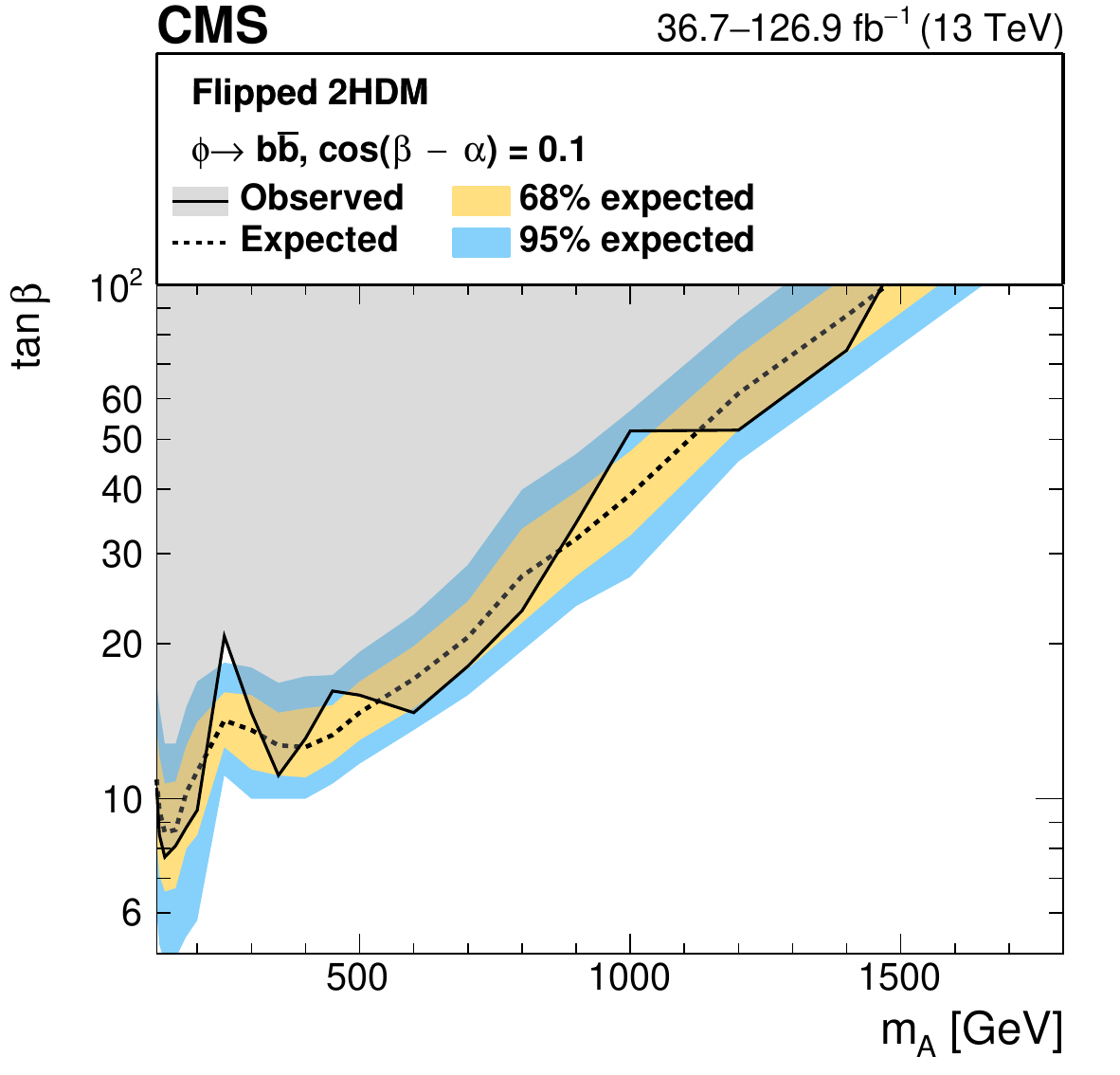}\end{minipage}
\vspace*{-2mm}
\caption{Observed and expected 95\%CL upper limits on $\tb$ as a function of $M_A=M_H$ from the CMS search for $b(b)H/A\to b(b)b\bar b$ with the full Run~II data, for $\cos(\beta-\alpha)=0.1$ in the Type II (left) and flipped (right) 2HDM~\cite{CMS:2025frm}.}
\label{fig:2HDM-typeII-flipped}
\vspace*{-1mm}
\end{figure}

\noindent \underline{Type II and flipped}. In the Type II and flipped models, the searches at high $\tb$ are dominated by the production in association with $b$ quarks, with $H/A\to\tau\tau$ in Type II and $H/A\to b\bar b$ in the flipped model, where the $\tau$ couplings are suppressed. The CMS search for $b(b)H/A\to b(b)b\bar b$ with the full Run~II data~\cite{CMS:2025frm}, interpreted in these two models for $\cos(\beta-\alpha)=0.1$, is shown in Fig.~\ref{fig:2HDM-typeII-flipped}: it excludes $\tb$ values above about 12--20 for $M_A=M_H$ between 300 and 700 GeV, and above about 40 for 1 TeV, the limits being slightly stronger in the flipped model in which the $b\bar b$ branching ratio is larger. 

In Type II, these constraints are weaker than those from the $\tau\tau$ channel discussed in \S \ref{sec:SUSY-LHC}, but in the flipped model, the $b\bar b$ channel is the most sensitive one at high $\tb$. At low $\tb$, the constraints in both models are similar to those in Type I and in the hMSSM, from the $t\bar t$, $hh$, $Zh$ and $VV$ channels, to which one should add the constraint $M_{H^\pm}\gsim500$--600 GeV from $b\to s\gamma$, which holds for all $\tb$ values in Type II and flipped models.

\begin{figure}[!h]
\centering
\begin{minipage}[c]{0.25\textwidth}\centering\includegraphics[width=\textwidth]{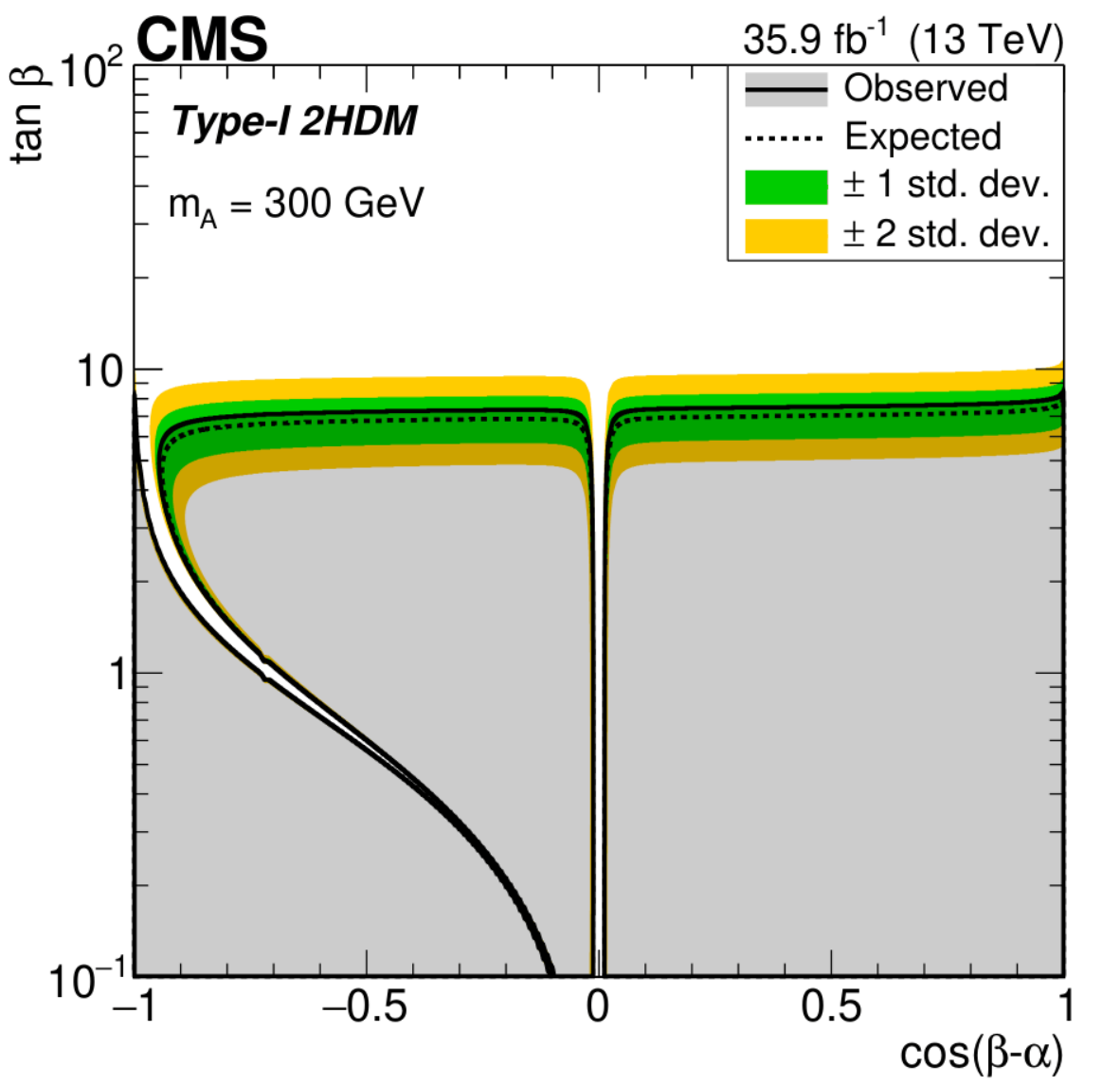}\end{minipage}\hspace*{-2mm}
\begin{minipage}[c]{0.25\textwidth}\centering\includegraphics[width=\textwidth]{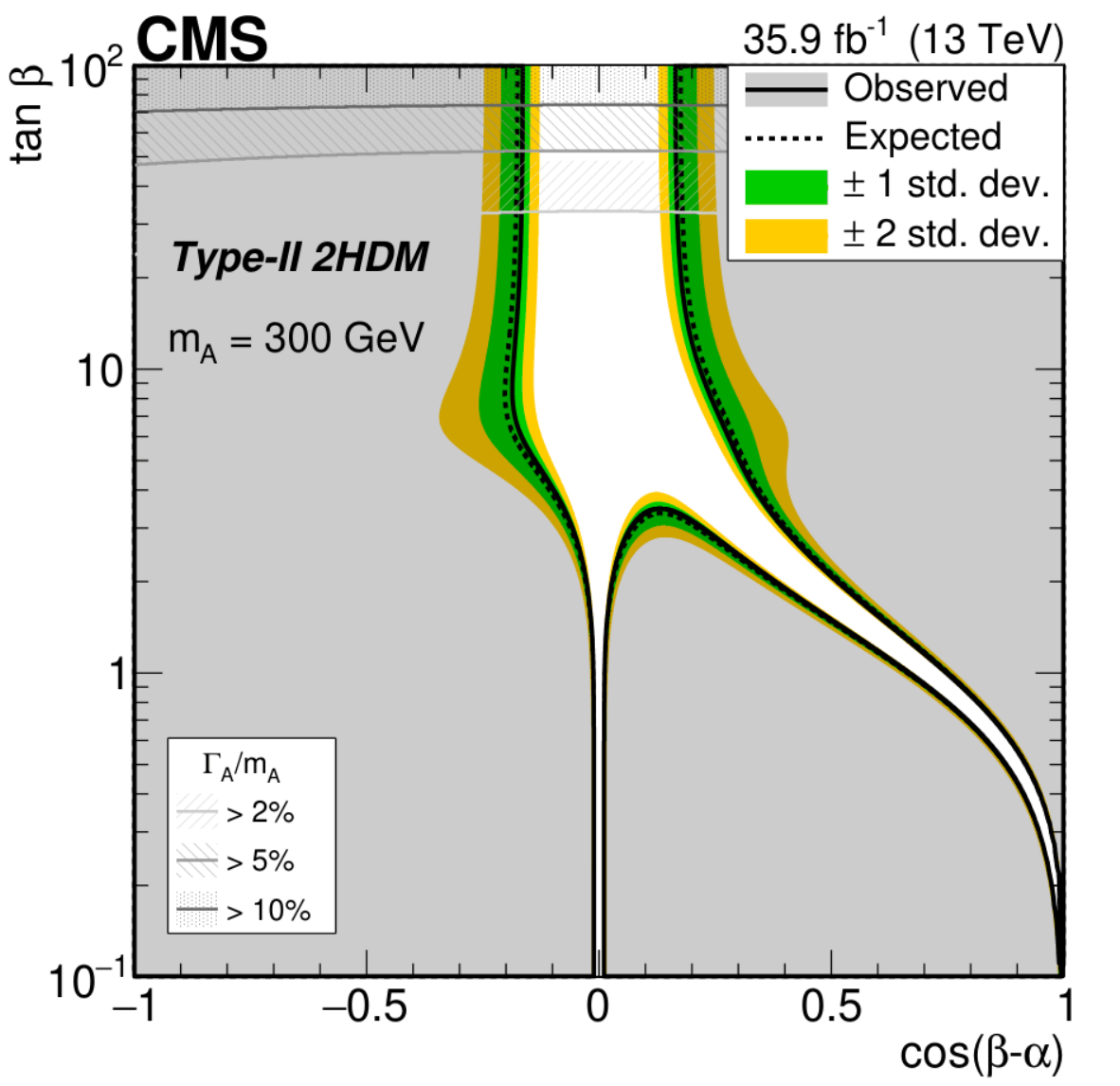}\end{minipage} \hspace*{-2mm}
\begin{minipage}[c]{0.25\textwidth}\centering\includegraphics[width=\textwidth]{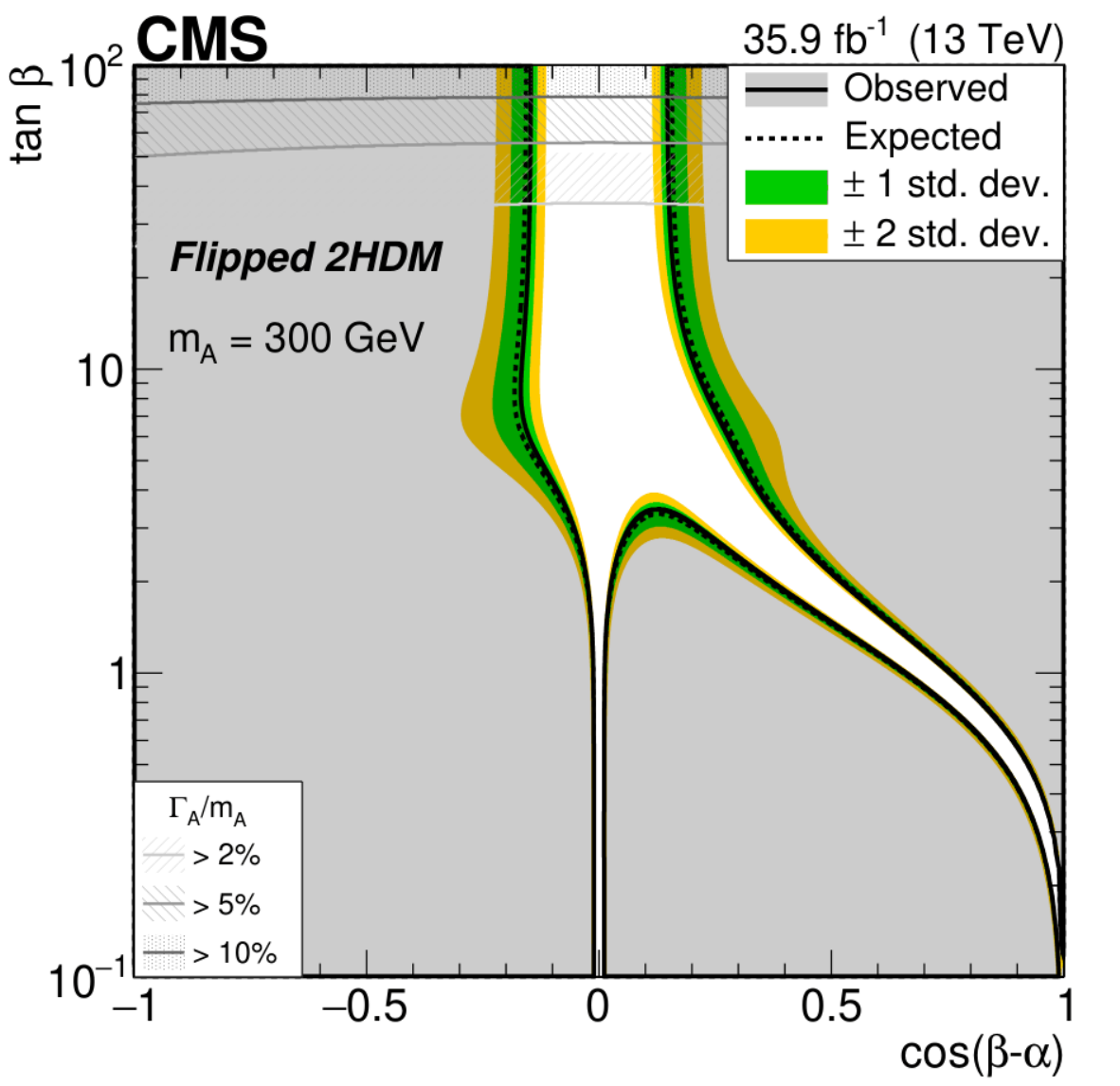}\end{minipage}\hspace*{-2mm}
\begin{minipage}[c]{0.25\textwidth}\centering\includegraphics[width=\textwidth]{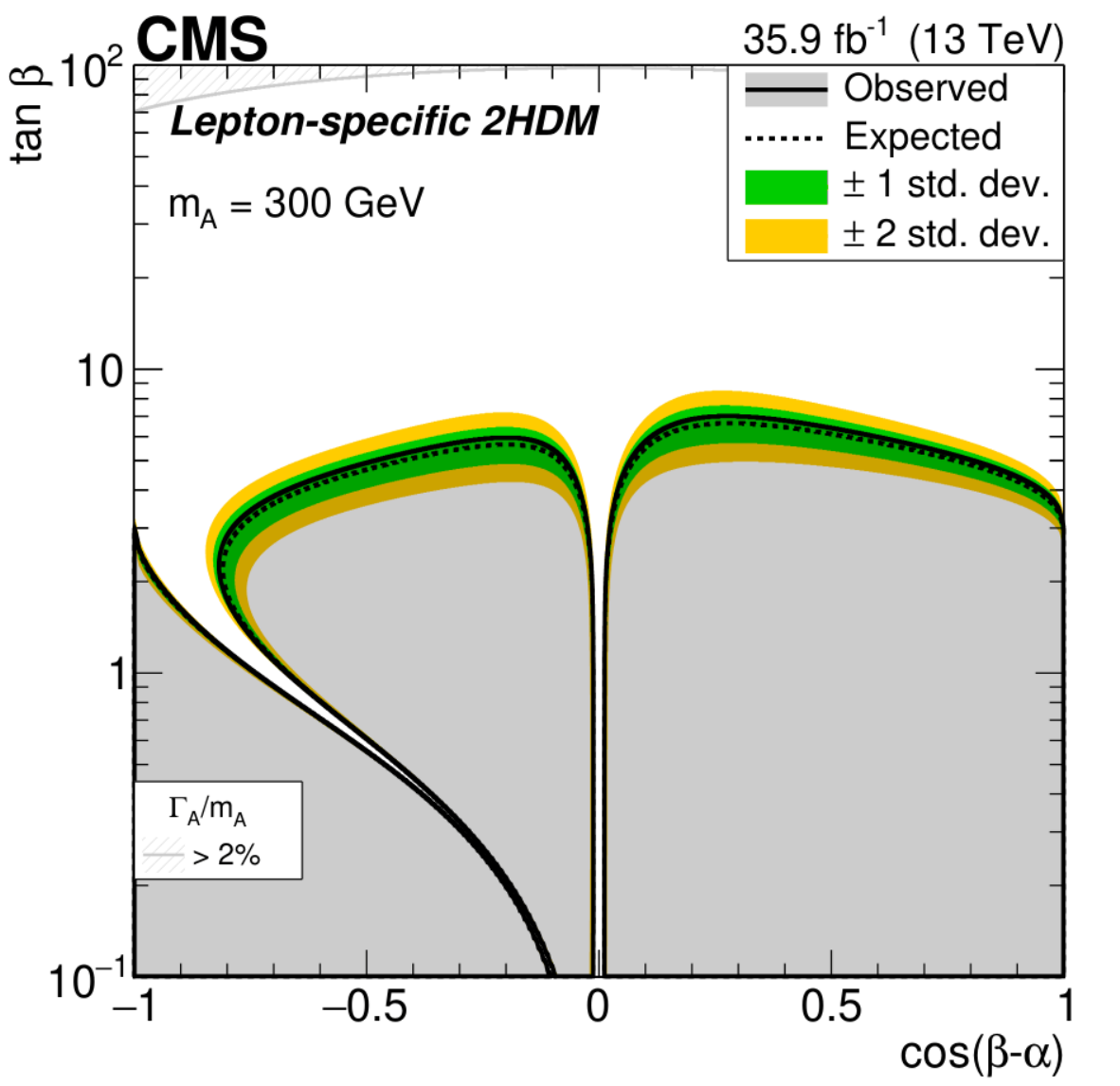}\end{minipage}
\caption{Observed and expected 95\%CL exclusion contours in the $[\cos(\beta-\alpha),\tb]$ plane from the CMS search for $A\to Zh(b\bar b)$ with 35.9 fb$^{-1}$ for $M_A=300$ GeV, in the Type I (upper left), Type II (upper right), flipped (lower left) and lepton--specific (lower right) 2HDMs; the excluded regions are shaded and the hatched areas indicate where the $A$ width is comparable to the experimental resolution~\cite{CMS:2019kca,CMS:2024phk}.}
\label{fig:2HDM-AZh-types}
\vspace*{-3mm}
\end{figure}

\noindent \underline{Comparison of the four types and the channel $A\to ZH$}. The dependence of the constraints on the Yukawa structure is best illustrated by the interpretation of a given search in the four types of 2HDM, which has been done by CMS for the search for the decay $A\to Zh$ with $h\to b\bar b$~\cite{CMS:2019kca}, as collected in Ref.~\cite{CMS:2024phk}. The excluded regions in the $[\cos(\beta-\alpha),\tb]$ plane for $M_A=300$ GeV are shown in Fig.~\ref{fig:2HDM-AZh-types}: as the $AZh$ coupling is proportional to $\cos(\beta-\alpha)$, the constraints vanish in the alignment limit $\cos(\beta-\alpha)=0$, but they are already very strong for $|\cos(\beta-\alpha)|\gsim0.05$. In Type I and in the lepton--specific model, in which the $A$ production rate in gluon fusion falls like $\cot^2\beta$, only the region of low $\tb$ values is excluded, $\tb\lsim6$--8 and $\tb\lsim3$--6, respectively. In Type II and in the flipped model, in which the $b\bar bA$ production and the $h\to b\bar b$ decay are enhanced at high $\tb$, almost the entire plane is excluded except for a narrow band around the alignment limit, which opens up at large $\tb$ values. 

\begin{figure}[!h]
\vspace*{-11mm}
\centerline{\hspace*{-2mm}
\begin{minipage}[c]{0.57\textwidth}\centering\includegraphics[width=\textwidth]{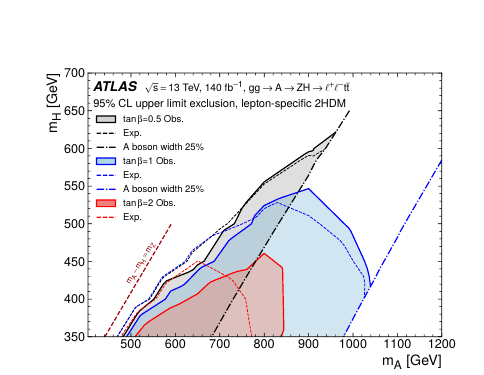}\end{minipage}\hspace*{-14mm}
\begin{minipage}[c]{0.57\textwidth}\centering\includegraphics[width=\textwidth]{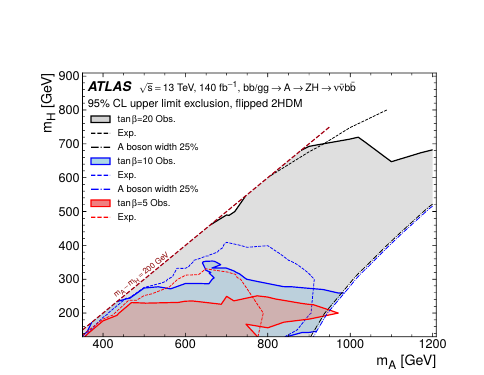}\end{minipage}
}
\vspace*{-1mm}
\caption{95\%CL exclusions from the ATLAS searches for $A\to ZH$ in the $[M_A,M_H]$ plane, in the $\ell\ell t\bar t$ channel for the Type I (or lepton--specific) 2HDM (left) and in the $\nu\bar\nu b\bar b$ channel for the flipped 2HDM (right), for several values of $\tb$~\cite{ATLAS:2024itc}.}
\label{fig:2HDM-AZH}
\vspace*{-2mm}
\end{figure}

When the CP--even $H$ state is lighter than $A$, the decay $A\to ZH$ is also possible, and it is not suppressed in the alignment limit as the $AZH$ coupling is proportional to $\sin(\beta-\alpha)$. The ATLAS searches for this process, in the $\ell\ell t\bar t$ final state for $M_H>2m_t$ and in the $\nu\bar\nu b\bar b$ final state, exclude large regions of the $[M_A,M_H]$ plane, as shown in Fig.~\ref{fig:2HDM-AZH} for Type I (or the lepton--specific model, which has the same quark couplings) at low $\tb$ and for the flipped model at high $\tb$~\cite{ATLAS:2024itc}: masses up to $M_A\approx1$ TeV and $M_H\approx600$--700 GeV are excluded, depending on $\tb$. This channel is particularly relevant for the large mass splittings required by a strong first--order electroweak phase transition, as discussed in the next chapters.

\begin{figure}[!h]
\centerline{\hspace*{-6mm}
\includegraphics[width=1.04\textwidth]{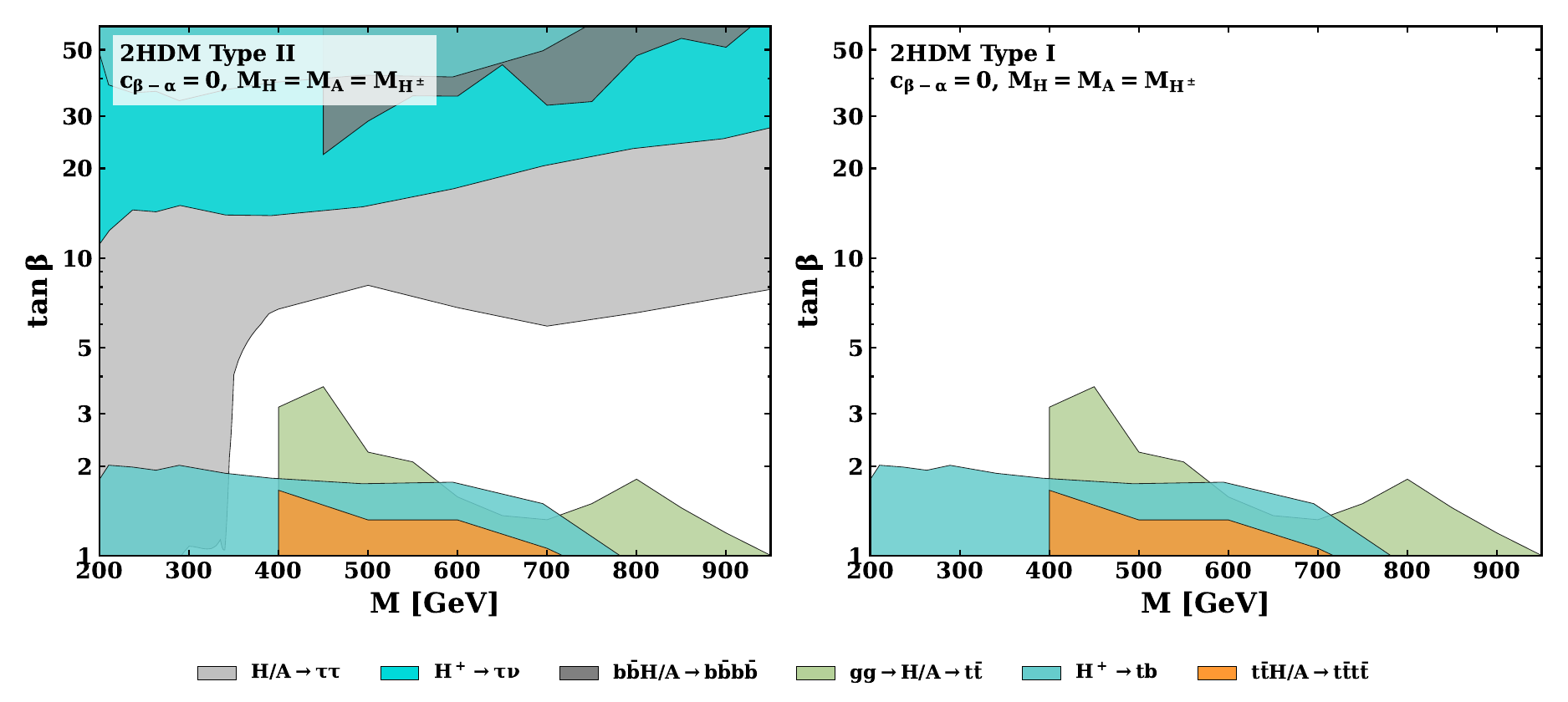}
}
\vspace*{-2mm}
\caption{Regions of the $[M,\tb]$ plane excluded at 95\%CL in the Type II (left) and Type I (right) 2HDM in the alignment limit with $M_H=M_A=M_{H^\pm}=M$, obtained from the fermionic channels of the ATLAS hMSSM summary of Fig.~\ref{ATLAS-all-hMSSM}.}
\label{fig:2HDM-align-summary}
\vspace*{-3mm}
\end{figure}

\noindent\underline{Summary in the alignment limit}. In the scenario that we have mostly considered, alignment, $\cos(\beta-\alpha)=0$, and degenerate heavy states, $M_H=M_A=M_{H^\pm}\equiv M$, the bosonic decays $H\to WW,ZZ,hh$ and $A\to Zh$ are absent and the heavy states are searched for only in the fermionic channels. The couplings of the $H,A,H^\pm$ states to fermions are then the same as in the hMSSM, which is close to the alignment limit for $M_A\gsim500$ GeV, in the Type II model, while in the Type I model all couplings are proportional to $\cot\beta$. The present constraints in the $[M,\tb]$ plane can thus be obtained from the hMSSM ones of Fig.~\ref{ATLAS-all-hMSSM}, keeping only the fermionic channels; they are shown in Fig.~\ref{fig:2HDM-align-summary}. In Type II, the high $\tb$ region is excluded by the $H/A\to\tau\tau$, $H^\pm\to\tau\nu$ and $b\bar bH/A$ searches and the low $\tb$ region by the $t\bar t$, four--top and $H^\pm\to tb$ searches, leaving a wedge at intermediate $\tb$ values which, contrary to the hMSSM, is not closed at low masses by the $h$ coupling measurements; in Type I, only the low $\tb$ region is constrained and, as the couplings of the heavy states to top quarks are the same, $\propto\cot\beta$, in the two models, the constraints there are identical. The constraints from flavor physics, which require $M_{H^\pm}\gsim 600$ GeV in Type II, should be added.

\subsection{Two--Higgs doublet models plus a singlet field}
\label{sec:2.3}

The 2HDM can be further extended by an additional singlet field~\cite{Muhlleitner:2016mzt,Ipek:2014gua,Bauer:2017ota,LHCDarkMatterWorkingGroup:2018ufk}. Such extensions are well motivated: the singlet can provide a more convenient portal to a dark matter sector; it naturally appears in supersymmetric extensions such as the NMSSM discussed in \S\ref{sec:NMSSM}; and it can help to achieve a strong first--order electroweak phase transition. The singlet can be a real CP--even, a real CP--odd, or a complex field containing both components. In all cases, the singlet mixes with the neutral components of the doublets, leading to a rich spectrum and to new decay modes of the Higgs bosons, and the couplings of the singlet--like states to the SM particles are inherited from their doublet components.\vspace*{-2mm}

\subsubsection{The 2HDM plus a real singlet}
\label{sec:2.3.1}

~~~\underline{The scalar potential and the Higgs spectrum}.

The extension of the 2HDM by a real singlet scalar field, often called the next--to--2HDM (N2HDM), combines the features of the two simplest extensions of the SM Higgs sector discussed in the previous sections: the singlet extension of \S\ref{sec:2.1} and the doublet extension of \S\ref{sec:2.2}~\cite{Chen:2013jvg,Muhlleitner:2016mzt}. Such models were first considered as a way to provide a scalar DM candidate in a 2HDM framework, when the singlet does not acquire a vev~\cite{Grzadkowski:2009iz,Drozd:2014yla}, and their early motivations are reviewed, e.g., in section~5.1 of Ref.~\cite{DawsonEnglertPlehn}. When the singlet develops a vev, it mixes with the CP--even components of the two doublets, and the model provides a rich Higgs spectrum with three CP--even states. It is then a simple and renormalizable framework in which the observed Higgs can be accompanied by both doublet-- and singlet--like states, lighter or heavier than 125 GeV, with Higgs--to--Higgs decays that are absent in the 2HDM in the alignment limit. Its Higgs sector also resembles that of the NMSSM discussed in \S\ref{sec:NMSSM}, but without the supersymmetric relations among the parameters, so that it can be used as a benchmark for the phenomenology of models with three CP--even states~\cite{Muhlleitner:2017dkd}.

 The N2HDM is obtained from the CP--conserving 2HDM with a softly broken $Z_2$ symmetry, $\Phi_1\to\Phi_1$ and $\Phi_2\to-\Phi_2$, by adding a real singlet field $\Phi_S$ that is odd under a second discrete symmetry $Z_2'$, $\Phi_S\to-\Phi_S$. The scalar potential reads~\cite{Muhlleitner:2016mzt}
\bea
V=V_{\rm 2HDM}(\Phi_1,\Phi_2)+\frac12m_S^2\Phi_S^2+\frac{\lambda_6}{8}\Phi_S^4+\frac{\lambda_7}{2}(\Phi_1^\dagger\Phi_1)\Phi_S^2+\frac{\lambda_8}{2}(\Phi_2^\dagger\Phi_2)\Phi_S^2\, ,
\label{eq:N2HDM-V}
\eea
where $V_{\rm 2HDM}$ is the potential of the 2HDM with a softly broken $Z_2$ symmetry given in eq.~(\ref{eq:scalar_potential}), and the additional terms contain the singlet mass term, its self--interaction $\lambda_6$ and the two portal couplings $\lambda_7$ and $\lambda_8$ to the doublets. All parameters are real. After electroweak symmetry breaking, the doublets acquire the vevs $v_1$ and $v_2$, with $v_1^2+v_2^2=v^2$ and $\tb=v_2/v_1$, and the singlet the vev $v_S$, $\Phi_S=v_S+\rho_S$, which breaks the $Z_2'$ symmetry spontaneously. The three minimization conditions allow the mass parameters $m_{11}^2$, $m_{22}^2$ and $m_S^2$ to be traded for $v$, $\tb$ and $v_S$. As the singlet is real, the charged and CP--odd sectors are the same as in the 2HDM: they contain the charged and neutral Goldstone bosons, the charged Higgs bosons $H^\pm$ and the pseudoscalar $A$. In the CP--even sector, the three fields $\rho_1$, $\rho_2$ and $\rho_S$ mix through a $3\times3$ mass matrix, whose off--diagonal elements involving the singlet are proportional to $\lambda_7 c_\beta vv_S$ and $\lambda_8 s_\beta vv_S$. It is diagonalized by an orthogonal matrix $R$ that can be parameterized by three mixing angles $\alpha_{1,2,3}$, varying in the range $-\pi/2\leq\alpha_i<\pi/2$,
\beq
\left(\begin{array}{c}H_1\\H_2\\H_3\end{array}\right)\!=\!R\left(\begin{array}{c}\rho_1\\\rho_2\\\rho_S\end{array}\right),
R\!=\!\left(\begin{array}{ccc}c_{\alpha_1}c_{\alpha_2}&s_{\alpha_1}c_{\alpha_2}&s_{\alpha_2}\\-(c_{\alpha_1}s_{\alpha_2}s_{\alpha_3}\!+\!s_{\alpha_1}c_{\alpha_3})&c_{\alpha_1}c_{\alpha_3}\!-\!s_{\alpha_1}s_{\alpha_2}s_{\alpha_3}&c_{\alpha_2}s_{\alpha_3}\\ \!-\!c_{\alpha_1}s_{\alpha_2}c_{\alpha_3}\!+\!s_{\alpha_1}s_{\alpha_3}&\!-\!(c_{\alpha_1}s_{\alpha_3}\!+\!s_{\alpha_1}s_{\alpha_2}c_{\alpha_3})&c_{\alpha_2}c_{\alpha_3}\end{array}\right),
\label{eq:N2HDM-R} \hspace*{5mm},
\eeq
with the three physical states ordered in mass, $M_{H_1}<M_{H_2}<M_{H_3}$; one of them is identified with the observed Higgs boson. In the limit $\alpha_2=\alpha_3=0$, the singlet decouples and one recovers the 2HDM with $\alpha_1=\alpha+\frac\pi2$. The model is then described by 12 independent real parameters, which can be chosen to be physical quantities:
\beq
\alpha_1\, ,\ \alpha_2\, ,\ \alpha_3\, ,\ \tb\, ,\ v\, ,\ v_S\, ,\ M_{H_1}\, ,\ M_{H_2}\, ,\ M_{H_3}\, ,\ M_A\, ,\ M_{H^\pm}\, ,\ m_{12}^2\, .
\label{eq:N2HDM-par}
\eeq
The quartic couplings $\lambda_1 \cdots \lambda_8$ can be then expressed in terms of these parameters~\cite{Muhlleitner:2016mzt}.

As the singlet does not couple to SM particles, the couplings of the CP--even states are those of the 2HDM, diluted by their singlet component. The $Z_2$ symmetry is extended to the Yukawa sector to avoid flavor--changing neutral currents, so that the four types of Yukawa couplings of the 2HDM, Type I, II, lepton--specific and flipped, are also present here. Normalized to the SM values, the couplings of the $H_i$ states to gauge bosons and, for instance in Type II, to up-- and down--type fermions read
\beq
g_{H_iVV}=c_\beta R_{i1}+s_\beta R_{i2}\, ,\qquad g_{H_iu\bar u}={R_{i2}}/{s_\beta}\, ,\qquad g_{H_id\bar d}={R_{i1}}/{c_\beta}\, ,
\label{eq:N2HDM-coupl}
\eeq
while in Type I all fermions have the coupling $R_{i2}/s_\beta$; the couplings of the $A$ and $H^\pm$ states are those of the 2HDM. The singlet admixture of the state $H_i$ is $\Sigma_i=R_{i3}^2$, and the couplings to gauge bosons satisfy the sum rule~\cite{Muhlleitner:2017dkd}
\bea
\Sigma_{i=1}^3 ~~g^2_{H_{iVV}}=1\, ,
\label{eq:N2HDM-sumrule}
\eea
so that the couplings of the observed $h$ state can be reduced both by its mixing with the other doublet state, as in the 2HDM, and by its singlet admixture, which reduces all its couplings by the common factor $(1-\Sigma_h)^{1/2}$. Finally, the trilinear couplings among the CP--even states, $\lambda_{H_iH_jH_k}$, which are absent or suppressed in the 2HDM alignment limit, are generated by the singlet portal couplings and allow for Higgs--to--Higgs decays $H_i\to H_jH_k$.

 \underline{Theoretical and experimental constraints, and Higgs phenomenology}. 
 
 The constraints on the potential are similar to those of the 2HDM, with additional conditions from the singlet sector~\cite{Muhlleitner:2016mzt,Arhrib:2018qmw}. The potential must be bounded from below in all field directions, which requires, in addition to the 2HDM conditions on $\lambda_{1\cdots5}$, that $\lambda_6>0$ and that the portal couplings $\lambda_{7,8}$ are not too negative compared to $\sqrt{\lambda_{1,2}\lambda_6}$. Perturbative unitarity of the scalar scattering amplitudes at high energy bounds the eigenvalues of the scattering matrices, which now involve $\lambda_{6,7,8}$ as well, below $8\pi$. Finally, the electroweak vacuum must be the global minimum of the potential, or at least sufficiently long--lived: the presence of a singlet allows for additional minima, for instance with $v_S=0$ or with vanishing doublet vevs, which must be checked numerically; this condition, which can be implemented with codes like {\tt ScannerS}~\cite{Muhlleitner:2020wwk}, excludes significant parts of the parameter space with large portal couplings. As a result, the heavy Higgs states cannot be too far from degenerate, and the masses of the doublet--like states and $\sqrt{m_{12}^2/(s_\beta c_\beta)}$ should be close to each other for heavy states, as in the 2HDM.

The indirect constraints from the electroweak precision observables and from flavor physics are essentially those of the 2HDM, since the singlet does not contribute at tree level to the oblique parameters and does not couple to fermions. The $S,T$ parameters require the charged Higgs mass to be close to that of one of the neutral states, $M_A$ or the mass of the heavy doublet--like CP--even state. The flavor constraints, in particular from $B\to X_s\gamma$, require $M_{H^\pm}\gsim500$--600 GeV in Type II and flipped models, while lower values are allowed in Type I and lepton--specific models at not too small $\tb$, as discussed in \S\ref{sec:2.2}. The measurements of the couplings of the observed Higgs constrain the mixing angles: with the data available in 2017, singlet admixtures of the $h$ state as large as 25\% in Type II and 55\% in Type I were still allowed, the most constraining measurements being $\mu_{VV}$ and $\mu_{\tau\tau}$, respectively~\cite{Muhlleitner:2017dkd}; with the full Run~II data, which constrain the coupling modifiers at the 5\% level (see chapter~1), the global signal strength limits the singlet admixture of the $h$ state to the level of 10\%. Finally, the direct searches for additional Higgs bosons at LEP and at the LHC constrain the masses and couplings of the singlet--like and doublet--like states, as discussed below. All these constraints are implemented in public codes such as {\tt ScannerS}~\cite{Muhlleitner:2020wwk}, with the decay widths and branching ratios provided by {\tt N2HDECAY}~\cite{Engeln:2018mbg}.

The N2HDM offers a much richer phenomenology than the 2HDM. First, the singlet--like state can be lighter or heavier than the observed Higgs, and its mass is not related to those of the doublet--like states; a light singlet--like state $H_1$ with a mass below 125 GeV is possible, as it has suppressed couplings to SM particles, $\propto (1-\Sigma_1)^{1/2}$, and can thus have escaped the searches at LEP and LHC. Second, the observed $h$ state can be any of the three CP--even states, $H_1$ or $H_2$, or even $H_3$ in some corners of the parameter space~\cite{Muhlleitner:2017dkd}. Third, the production rates of the singlet-- and doublet--like states are reduced by their admixtures, $\sigma(H_i)\!=\!(1\!-\!\Sigma_i)\sigma_{\rm 2HDM}$ to a good approximation, while their decay pattern is that of a 2HDM state of the same mass, unless Higgs--to--Higgs decays are kinematically open. Fourth, and most characteristic, the trilinear couplings among the CP--even states allow for the decays
\beq
H_3\to H_1H_1\, ,\ H_1H_2\, ,\ H_2H_2\, ; \ H_2\to H_1H_1\, ; \ H_i\to ZA\, ,\ W^\pm H^\mp\, ;\ A\to ZH_i\, ,
\label{eq:N2HDM-HtoHH}
\eeq
the latter being controlled by the gauge couplings and thus not suppressed by mixing angles. In particular, the decays $H_3\to H_1H_2$ into two different CP--even Higgs bosons, one of them being the observed state, are a distinctive feature of the model compared to the 2HDM with its two CP--even states; they also occur in the complex singlet extension of the SM, e.g. the CxSM~\cite{Costa:2015llh}, and they can have large rates~\cite{Muhlleitner:2017dkd}. The resonant production of Higgs pairs, $gg\to H_3\to hh$ or $hH_1$, can thus lead to $H_iH_j$ or ``$XY$'' signals with cross sections that exceed by far that of SM Higgs pair production, and give access to the trilinear couplings among the Higgs states. If the singlet state is lighter than $\frac12M_h$, the decays of the observed Higgs $h\to H_1H_1$ are possible; they are constrained by the global fit of the $h$ signal strengths, which limits the branching ratio of such undetected decays to about 10\%, and by the direct searches for exotic Higgs decays into $4b$, $2b2\mu$, $2b2\tau$, $4\mu$ or $4\gamma$ final states~\cite{Cepeda:2021rql}.

An interesting feature appears in the Type I model, in which all fermion couplings of the CP--even states are proportional to $R_{i2}/s_\beta$: for $R_{12}\approx0$, the light state $H_1$ can be quasi--fermiophobic, while its coupling to $W$ bosons, $c_\beta R_{11}$, is not suppressed. In this case, the decay $H_1\to\gamma\gamma$, mediated by the $W$ boson loop, becomes dominant even for masses below 100 GeV~\cite{Arhrib:2018qmw}. Combined with the decay $h\to H_1H_1$, which could have a branching ratio of up to about 25\% while being compatible with the LHC Higgs data available at the time, this leads to the striking signature $pp\to h\to H_1H_1\to4\gamma$, which is constrained by the ATLAS searches for multi--photon final states but still allowed in a large part of the parameter space~\cite{Arhrib:2018qmw}. The heavier singlet--like state $H_3$ can then decay dominantly into $W^+W^-$ below the $t\bar t$ threshold, or into pairs of lighter Higgs bosons, $H_3\to H_1H_1$ being even the dominant mode in some regions~\cite{Arhrib:2018qmw}.

\begin{figure}[!h]
\centering
\vspace*{-2mm}
\begin{minipage}[c]{0.98\textwidth}\centering\includegraphics[width=\textwidth]{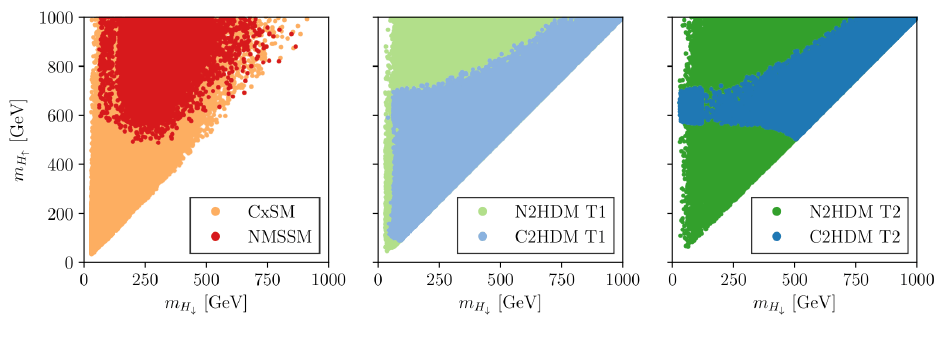}\end{minipage}
\vspace*{-4mm}
\caption{Masses of the two non--SM--like neutral CP--even states $H_\downarrow$ and $H_\uparrow$ for points passing all constraints in the CxSM and NMSSM (left), the Type I N2HDM and C2HDM (middle) and the Type II N2HDM and C2HDM (right)~\cite{Muhlleitner:2017dkd}.}
\label{fig:N2HDM-masses}
\vspace*{-2mm}
\end{figure}

\begin{figure}[!h]
\centering
\vspace*{-3mm}
\begin{minipage}[c]{0.55\textwidth}\centering\includegraphics[width=\textwidth]{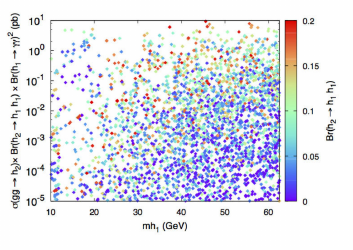}\end{minipage}
\vspace*{-3mm}
\caption{The rate $\sigma(gg\to H_2)\times{\rm BR}(H_2\to H_1 H_1)\times{\rm BR}(H_1\to\gamma\gamma)^2$ as a function of $M_{H_1}$ in the Type I 2HDM plus a real singlet, with $H_2$ the observed Higgs boson; the color code indicates ${\rm BR}(H_2\to H_1 H_1)$~\cite{Arhrib:2018qmw}.}
\label{fig:N2HDM-4gamma}
\vspace*{-3mm}
\end{figure}

The allowed mass spectrum of the N2HDM is illustrated in Fig.~\ref{fig:N2HDM-masses}, which shows the masses of the two neutral CP--even states other than the observed Higgs boson, $H_\downarrow$ (the lighter) and $H_\uparrow$ (the heavier), for the points passing all the theoretical and experimental constraints, in the Type I (middle) and Type II (right) N2HDM, compared with the complex singlet extension of the SM and the NMSSM (left) and with the CP--violating 2HDM discussed in \S\ref{sec:2.5.2}~\cite{Muhlleitner:2017dkd}. In both N2HDM types, a large range of masses is allowed and one of the states can be lighter than the observed Higgs boson, the Type II model being more constrained, in particular by the flavor constraints on the charged Higgs mass. The striking signature of a light fermiophobic state in the Type I model is illustrated in Fig.~\ref{fig:N2HDM-4gamma}, which shows the rate $\sigma(gg\to H_2)\times{\rm BR}(H_2\to H_1 H_1)\times{\rm BR}^2(H_1\to\gamma\gamma)$ for the four--photon final state, with $H_2$ the observed Higgs boson, as a function of $M_{H_1}$, the color code giving ${\rm BR}(H_2\to H_1 H_1)$: rates up to several pb are possible for $M_{H_1}$ between 10 and 60 GeV~\cite{Arhrib:2018qmw}.

\underline{LHC searches and some observed excesses of events}. 

\begin{figure}[!h]
\centering
\vspace*{-2mm}
\begin{minipage}[c]{0.29\textwidth}\centering\includegraphics[width=\textwidth]{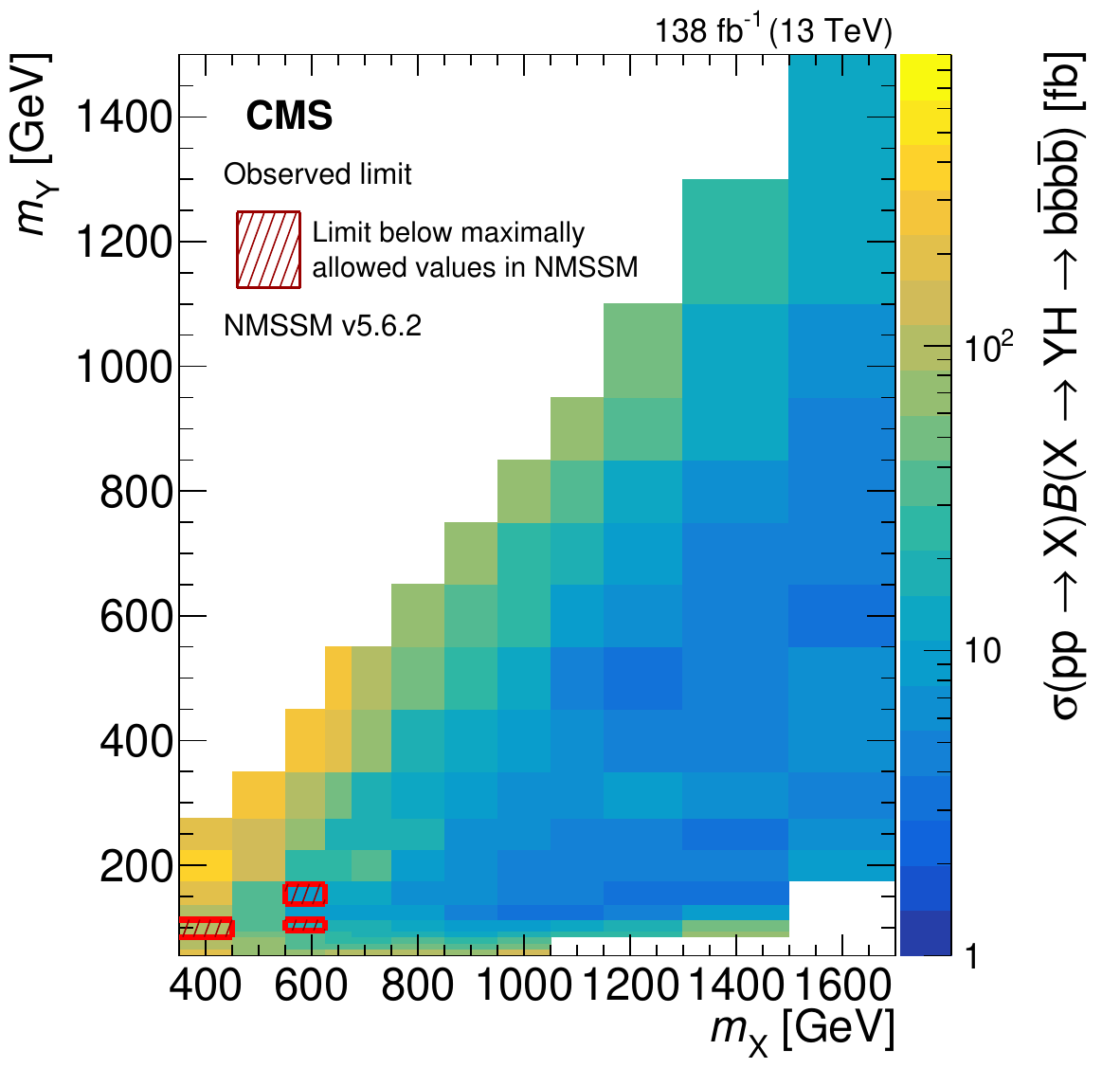}\end{minipage}\hspace*{2mm}
\begin{minipage}[c]{0.63\textwidth}\centering\includegraphics[width=\textwidth]{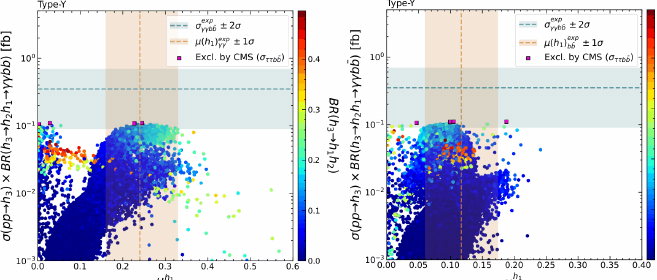}\end{minipage}
\vspace*{-2mm}
\caption{Left: 95\%CL upper limits on $\sigma(pp\!\to\! X\to\! YH\!\to \!4b)$ in the $[M_X,M_Y]$ plane from the CMS search with 138 fb$^{-1}$; the hatched squares are where the limit is below the maximal NMSSM~\cite{Sopczak:2026}. Right: $\sigma(pp\!\to \! H_3)\times{\rm BR}(H_3\! \to \! H_2H_1\! \to\!\gamma\gamma b\bar b)$ in the flipped N2HDM as a function of $\mu_{\gamma\gamma}$ and $\mu_{b\bar b}$ of the 95 GeV state $H_1$; the horizontal (vertical) band is the $2\sigma$ range of the CMS excess at 650 GeV (the measured 95 GeV signal strengths); the color code indicates ${\rm BR}(H_1\to\gamma\gamma)$ or ${\rm BR}(H_1\to b\bar b)$~\cite{Boukidi:2025n2hdm}.}
\label{fig:N2HDM-LHC}
\vspace*{-8mm}
\end{figure}

The N2HDM is a natural framework for the interpretation of the searches for the resonant production of two different scalars, $pp\to X\to Yh$ with $h$ the observed Higgs boson and $Y$ a new scalar, which have been performed by ATLAS and CMS with the full Run~II data in the $b\bar bb\bar b$, $b\bar b\tau\tau$ and $b\bar b\gamma\gamma$ final states; in the N2HDM, $X=H_3$ is the heavy doublet--like state and $Y=H_1$ the singlet--like one. The CMS search in the $b\bar bb\bar b$ final state, for instance, sets the limits shown in the left panel of Fig.~\ref{fig:N2HDM-LHC} in the $[M_X,M_Y]$ plane, which exclude the maximal rates allowed in singlet extensions such as the NMSSM only in a small region with $M_X\approx500$--600 GeV and $M_Y\approx100$ GeV~\cite{Sopczak:2026}. 
These searches, together with those for $X\to hh$ and for the single production of the heavy doublet--like states discussed in \S\ref{sec:2HDM-LHC}, constrain the parameter space of the model. The light singlet--like states are also constrained by the searches for exotic decays of the observed Higgs boson, $h\to H_1H_1$, which have been interpreted by ATLAS in the four types of 2HDM plus singlet models, for several values of $\tb$, with the early Run~II data~\cite{ATLAS:2018HaaPUB}; the limits obtained with the full Run~II data in the most sensitive channels have been discussed in \S\S\ref{sec:2.1.2} and~\ref{sec:NMSSM-searches}.

As discussed in the latter section, several mild excesses have been reported near 95 GeV, at LEP in the $b\bar b$ channel and at the LHC in the $\gamma\gamma$ and $\tau\tau$ channels, and at 650 GeV in the CMS $X\to Yh \to\gamma\gamma b\bar b$ search with $M_Y\approx95$ GeV. In the N2HDM, the 95 GeV state can be identified with the singlet--like $H_1$, with a doublet component of order 10\% that gives the reduced couplings, and the 650 GeV state with the doublet--like $H_3$ decaying into $H_1h$. It was shown earlier that the lightest state of the N2HDM can describe the CMS diphoton and $\tau\tau$ excesses near 95 GeV simultaneously, together with the LEP $b\bar b$ excess, while the second state reproduces the properties of the observed Higgs boson~\cite{Biekotter:2022jyr}. A scan of the Type II and flipped (Type Y) N2HDM, including all the theoretical, flavor, electroweak and Higgs constraints, shows that the diphoton and $b\bar b$ excesses at 95 GeV and the $\gamma\gamma b\bar b$ excess at 650 GeV can be described simultaneously~\cite{Boukidi:2025n2hdm}. This is illustrated in the right panel of Fig.~\ref{fig:N2HDM-LHC} for the flipped model, where the rate $\sigma(pp\to H_3)\times{\rm BR}(H_3\to H_2H_1\to\gamma\gamma b\bar b)$ is shown as a function of the signal strengths $\mu_{\gamma\gamma}$ and $\mu_{b\bar b}$ of the 95 GeV state: a number of points fall in the intersection of the horizontal band, which corresponds to the $2\sigma$ range of the CMS 650 GeV excess, and of the vertical bands, which correspond to the measured 95 GeV signal strengths; the $\tau\tau$ excess is more difficult to accommodate.

\clearpage
\subsubsection{The 2HDM plus a pseudoscalar: the 2HD+a model}
\label{sec:2.3.2}

Another scenario which has attracted much interest is the 2HDM extended by a pseudoscalar singlet field $a_0$, often called the 2HD+a model. Its main virtue is that it induces, in a gauge invariant and renormalizable manner, a coupling of the form $a\bar f\gamma_5f$ between a light pseudoscalar $a$ and the SM fermions, through the mixing with the pseudoscalar state $A$ of the 2HDM~\cite{Ipek:2014gua,Goncalves:2016iyg,Bauer:2017ota,Tunney:2017yfp,LHCDarkMatterWorkingGroup:2018ufk}. This makes it the simplest consistent realization of a pseudoscalar portal to a singlet fermionic DM particle, and it has been adopted by the LHC Dark Matter Working Group and the ATLAS and CMS collaborations as one of the reference ``next generation'' simplified models for DM searches~\cite{LHCDarkMatterWorkingGroup:2018ufk}. Independently of DM, it provides a light pseudoscalar Higgs boson with suppressed couplings to SM particles, a feature also present in the NMSSM, and a rich phenomenology at colliders.

\underline{The scalar potential and the Higgs spectrum}. 

The most general scalar potential of the model with an additional pseudoscalar reads~\cite{LHCDarkMatterWorkingGroup:2018ufk}
\begin{equation} 
V = V_{\rm 2HDM}(\Phi_1,\Phi_2) + \frac{1}{2} M_{a_0}^2 a_0^2+\frac{\lambda_a}{4}a_0^4
+\left(i \kappa a_0 \Phi^{\dagger}_1\Phi_2+\mbox{h.c.}\right)+\left(\lambda_{1P}a_0^2 \Phi_1^{\dagger}\Phi_1+\lambda_{2P}a_0^2 \Phi_2^{\dagger}\Phi_2\right), 
\end{equation} 
where $V(\Phi_1,\Phi_2)$ is the potential of the 2HDM given in eq.~(\ref{eq:scalar_potential}), and $\kappa$, $\lambda_{1P}$ and $\lambda_{2P}$ are the new couplings, assumed to be real, between the two doublets and the pseudoscalar $a_0$ state\footnote{When the models serves as a DM portal, the DM particle is taken to be a fermion $\chi$, singlet under the SM gauge group, which couples to the field $a_0$ according to $\mathcal{L}=i g_\chi a_0 \bar \chi i \gamma^5 \chi$.}. After EWSB, the scalar sector consists of two CP--even states $h,H$, two CP--odd states $a_0,A_0$ and a pair of charged Higgs bosons $H^{\pm}$. In addition to the mixing angles $\alpha$ and $\beta$ of the 2HDM, there is an extra mixing angle $\theta$, generated by the trilinear coupling $\kappa$, which relates the current states $(A_0,a_0)$ to the physical CP--odd eigenstates $(A,a)$,
\begin{equation}
\left(
\begin{array}{c} A_0 \\ a_0 \end{array} \right)= \Re_\theta \left(
\begin{array}{c} A \\ a \end{array} \right) \, \quad 
{\rm with} \quad 
\tan2\theta=\frac{2 \kappa v}{M_{A}^2-M_{a}^2}\;.
\end{equation}

As in the previous cases, several variants of the model can be considered, depending on the couplings of the Higgs doublets to the SM fermions. We focus here on the Type II model when the alignment limit $\beta-\alpha=\frac12 \pi $ is imposed, and assume the mass degeneracy of the $H,A,H^{\pm}$ states, which are both favored by the constraints discussed earlier. In this setup, the Lagrangian of the model in the mass basis can be decomposed into two main contributions (we omit the terms involving only the $h,H,A,H^{\pm}$ states, which are not relevant here), 
$\mathcal{L}=\mathcal{L}_{\rm Yuk}+\mathcal{L}_{\rm scalar}$,  where $\mathcal{L}_{\rm Yuk}$ contains the Yukawa interactions with the SM fermions
\begin{equation}
\mathcal{L}_{\rm Yuk}=\sum_f \frac{m_f}{v}\bigg[ g_{hff} h \bar f f+g_{Hff}
H\bar f f- i g_{Aff}  \bar f \gamma_5 f-i g_{aff} a \bar f \gamma_5 f \bigg] \, , \end{equation}
where the couplings $g_{\phi ff}$ for the 2HDM CP--even and charged fields are given in Table \ref{table:2hdm_type}, while the Yukawa couplings of the pseudoscalar states are given by 
\begin{align}
& g_{Auu}=~{\cos\theta}/{\tan\beta},\,\,\,\, g_{Add}=g_{Aee}=~\cos\theta \tan\beta ,\nonumber\\
& g_{auu}=-{\sin\theta}/{\tan\beta},\,\,\,\,g_{add}=g_{aee}=-\sin\theta \tan\beta, 
\end{align}
$\mathcal{L}_{\rm scal}$  contains the trilinear interactions between the CP-even Higgs and pseudoscalar fields:
\begin{align}
& ~~~~~~~~~~~~~~~~~~~~~~~~~   \mathcal{L}_{\rm scal}=\lambda_{haa}h aa+\lambda_{aAh}h aA+\lambda_{AAh}h AA\, ,\nonumber\\
&   \lambda_{haa}=\frac{1}{M_h v}\left[\left(M_h^2+2 M_H^2-2 M_a^2-2 \lambda_3 v^2\right)\sin^2 \theta-2 \left(\lambda_{P1} \cos^2 \beta+\lambda_{P2}\sin^2 \beta\right)v^2 \cos^2 \theta \right] \, , \nonumber\\
& \lambda_{hAa}=\frac{1}{M_H v}[M_h^2+M_H^2-M_a^2-2 \lambda_3 v^2+2 \left(\lambda_{P1}\cos^2 \beta+\lambda_{P2}\sin^2 \beta\right)v^2]\sin\theta \cos\theta \, , \nonumber\\
& \lambda_{hAA}=\frac{1}{M_H v}\left[\cot2\beta\left(2 M_h^2-2 \lambda_3 v^2\right)\sin^2 \theta+\sin 2\beta\left(\lambda_{P1}-\lambda_{P2}\right)v^2 \cos^2 \theta\right].
\end{align}
In the alignment limit, the pseudoscalars couple only to the SM--like Higgs state $h$ among the CP--even states. The light pseudoscalar $a$ thus inherits the couplings of the 2HDM pseudoscalar to fermions, reduced by $\sin\theta$, and has no tree--level couplings to gauge bosons.

As for the theoretical constraints on then model,  one should impose the usual conditions on the quartic couplings of the potential. Assuming $\lambda_{P1},\lambda_{P2}>0$, they are analogous to those of the 2HDM given in eqs.~(\ref{eq:up1})--(\ref{eq:up2}). It is nevertheless useful to mention explicitly the requirements on the coupling $\lambda_3$ for the scalar potential to be bounded from below,
\begin{align}
 \lambda_3 > 2 \lambda,\,\,\,\,\,\,\lambda=\frac{M_h^2}{2 v^2} , \
 \lambda_3 > \frac{M_A^2-M_a^2}{v^2}\sin^2 \theta -2 \lambda \cot^2 2\beta \, ,
\end{align}
where the last term has been obtained under the assumption $M_A \gg M_a$. Combining these conditions with the perturbativity requirement $\lambda_3 < 4 \pi$ shows that, for $\sin\theta \neq 0$, the mass splitting between the $a$ and $A$ states cannot be arbitrarily large. The non--decoupling of the heavy scalar sector is further enforced by the requirement of perturbative unitarity of the $aa, aA$ and $AA$ scattering amplitudes into gauge bosons~\cite{Goncalves:2016iyg},
\begin{align}
\label{eq:uni}
|\Lambda_{\pm}| \leq 8 \pi \nonumber, \mbox{ where } 
\Lambda_{\pm} v^2 = \Delta_H^2 - \Delta^2_a (1-\cos 4\theta)/8 \pm \sqrt{ {\Delta_H^2}{v^2}+ \Delta_a^4 (1-\cos4 \theta)/8  } , 
\end{align}
where $\Delta_a=M_A^2-M_a^2$ and $\Delta_H =M^2-M_{H^{\pm}}^2+2 M_W^2- \frac12 M_h^2$ with $M=M_A=M_{H^{\pm}}$. In the limit $M\gg M_a$ and for maximal mixing, $\sin2\theta=1$, there is an upper bound on $M_A$ of about 1.4 TeV.  The constraint is however, weakened for smaller values of $\sin2\theta$.

\underline{Experimental constraints and LHC phenomenology}. 

In the Type II setup considered, the lower bound $M_{H^\pm}>570$ GeV from flavor transitions~\cite{Misiak:2017bgg} also applies to the common mass of the heavy states, while the electroweak precision data are satisfied by the mass degeneracy. For $M_a \leq \frac12 M_h$, large couplings between the light $a$ and the SM--like $h$ boson lead to the decay $h\rightarrow a a$, with a partial width~\cite{Ipek:2014gua}
\begin{align}
\Gamma(h \rightarrow a a)= \frac{|g_{haa}|^2 M_a}{8 \pi} \sqrt{1- 4 M_a^2/M_h^2 }, 
\end{align}
which is constrained by the direct searches for light pseudoscalar states at the LHC in the $4b$, $2b 2\ell$ and $4\ell$ (with $\ell=\mu$ or $\tau$) modes~\cite{Khachatryan:2017mnf}, as well as by the Higgs signal strengths and the limits on invisible Higgs decays discussed in chapter~1. A light $a$ state is also constrained by the LEP searches: the associated production of the $a$ state with $b\bar b$ and $\tau^+\tau^-$ pairs in $Z$ decays at LEP1 constrains the $ab\bar b$ and $a\tau^+\tau^-$ couplings to be smaller than those of a SM Higgs boson, as the $Z\to b\bar bh$ and $Z\to h\tau^+\tau^-$ topologies with a light SM--like $h$ boson have been searched for without success~\cite{Djouadi:1990ms,LEPHiggs}; couplings of the $a$ state to gauge bosons generated by loops of new particles are constrained by the searches for the exotic decay $Z\to a\gamma$~\cite{LEPHiggs}; and the $Zha$ coupling is constrained by the LEP2 searches $e^+e^-\to ha$. Finally, $B$--physics, in particular the $B_s\to\mu^+\mu^-$ decay, constrains non--negligible $ab\bar b$ couplings.

The most important probes of a light pseudoscalar at the LHC are the decays $h \rightarrow aa$ and $h \rightarrow Za$~\cite{Goncalves:2016iyg,Haisch:2018kqx} which have been discussed in \S 3.1.2. The decay $h \rightarrow aa$ has been extensively searched for in the $4\mu$~\cite{Khachatryan:2015wka,CMS-PAS-HIG-16-035}, $2\mu2\tau$~\cite{Sirunyan:2018mbx}, $2\mu 2 b$~\cite{Sirunyan:2018pzn}, $2\tau 2b$~\cite{Aad:2015sva} and $4\tau$~\cite{Khachatryan:2015nba,Khachatryan:2017mnf} final states; see  Fig.~\ref{fig:ALP-LHC} (right) for the latter channel. The $h \rightarrow Za$ mode has also been searched for and, again, it has been discussed in \S 3.1.2 and an illustration was given in Fig.~\ref{fig:ALP-LHC} (left).  The heavy states can be searched for in the channels discussed for the 2HDM, with additional cascade decays such as $A\to ha$, $H\to Za$ and $H^\pm\to W^\pm a$, which are not suppressed by the mixing angle $\theta$. 

\begin{figure}[!h]
\centering
\vspace*{-1mm}
\begin{minipage}[c]{0.49\textwidth}\centering\includegraphics[width=\textwidth]{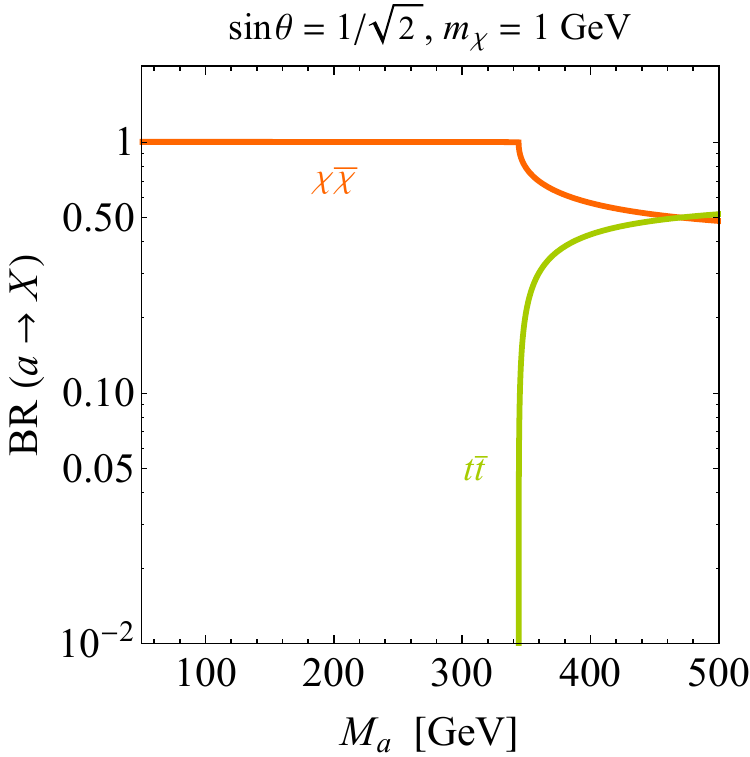}\end{minipage}\hfill
\begin{minipage}[c]{0.49\textwidth}\centering\includegraphics[width=\textwidth]{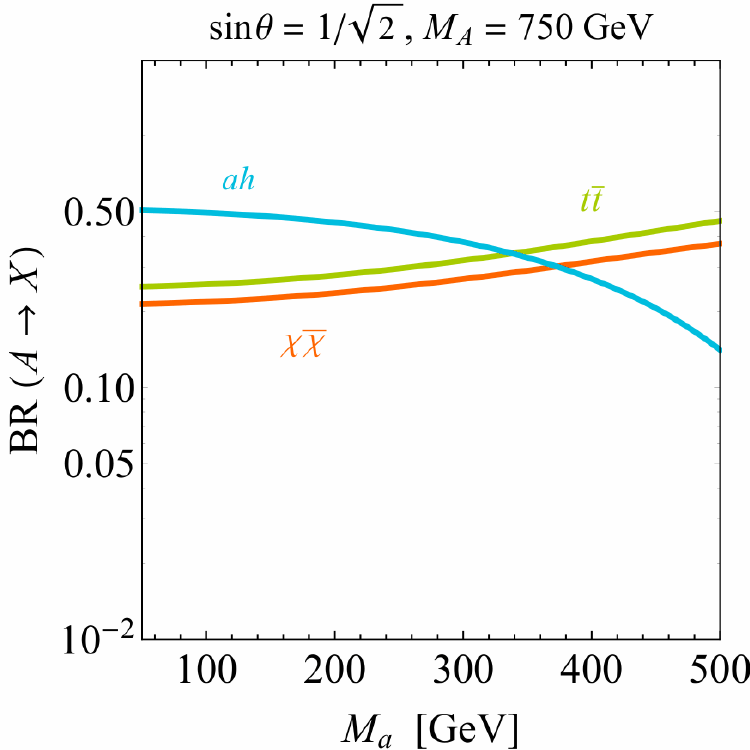}\end{minipage}
\vspace*{-1mm}
\caption{Branching ratios of the light pseudoscalar $a$ as a function of its mass for $m_\chi=1$ GeV and $M_H=M_A=M_{H^\pm}=750$ GeV (left), and of the heavy pseudoscalar $A$ with $M_A=750$ GeV as a function of $M_a$ (right), in the 2HD+a model with $\tb=1$, $\sin\theta=1/\sqrt2$ and a coupling to the DM particle $\chi$ of order 1~\cite{Bauer:2017ota}.}
\label{fig:2HDa-BR}
\vspace*{-1mm}
\end{figure}

The decay pattern of the pseudoscalar states, which drives the phenomenology of the model, is illustrated in Fig.~\ref{fig:2HDa-BR} for $\tb\!=\!1$ and $\sin\theta\!=\!1/\sqrt2$, i.e.\ maximal $A$--$a$ mixing~\cite{Bauer:2017ota}. In the left panel, the branching ratios of the lighter $a$ are shown as a function of its mass for a light DM particle, $m_\chi=1$ GeV, and $M_H\!=\!M_A\!=\!M_{H^\pm}\!=\!750$ GeV: below the $t\bar t$ threshold, $a$ decays almost exclusively into DM pairs, while above it the $a\to t\bar t$ mode increases and reaches about 50\% for $M_a\!=\!500$ GeV. In the right panel, the branching ratios of the heavy $A$ with $M_A\!=\!750$ GeV are shown as a function of $M_a$: the cascade decay $A\to ah$, which is not suppressed by mixing, is dominant for a light pseudoscalar, with a branching ratio of about 50\% for $M_a\approx100$ GeV, while the $A\to t\bar t$ and invisible $A\to\chi\chi$ decays become more important for heavier $a$ states. These decay patterns explain why the model is mainly probed through the mono--$h$ and mono--$Z$ signatures resulting from the production of the heavy states, followed by $A\to ah$, $H\to Za$ and $a\to\chi\chi$~\cite{Bauer:2017ota}.

\underline{LHC searches}. 

The model has mostly been probed through its DM signatures, proposed by the LHC DM working group~\cite{LHCDarkMatterWorkingGroup:2018ufk}: mono--$X$ final states, in which $a$ or $A$, produced either directly or in the decays of heavy states, decays into a pair of DM particles. These are missing transverse energy accompanied by an $h$, $Z$ or $W$ boson, mono--jets and the associated production of the pseudoscalar with heavy quarks, in which it is produced in gluon fusion; the four--top signature $pp \rightarrow a t\bar t\rightarrow t\bar tt\bar t$ is relevant as well. A first study of these processes has been performed by the ATLAS collaboration with 36 fb$^{-1}$ of data at $\sqrt s=13$ TeV~\cite{ATLAS:2018vvx}.

\begin{figure}[!ht]
\vspace*{-1mm}
\centerline{\hspace*{.3cm} \includegraphics[scale=0.85]{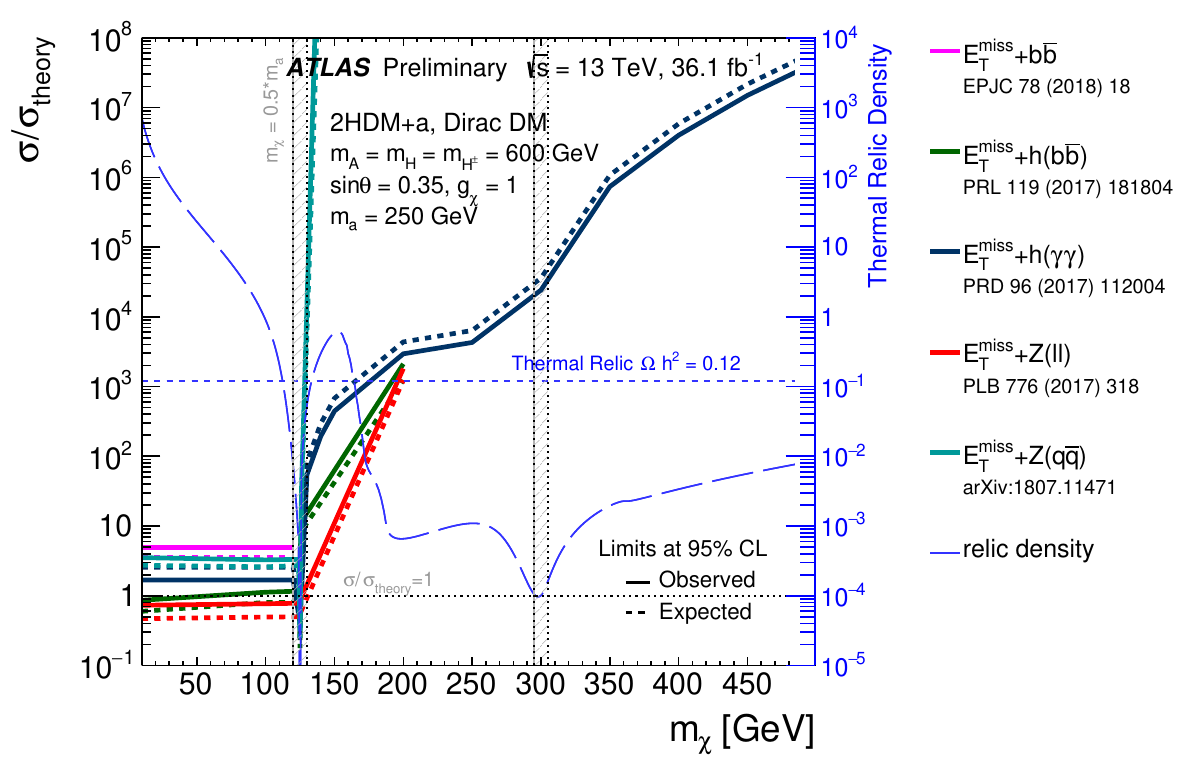}  }
\vspace*{-1mm}
\caption{95\% CL observed and expected exclusion limits for the 2HD+a model as a function of the DM mass $m_\chi$, expressed in terms of the ratio of the excluded cross section to the nominal one. The relic density is superimposed and described by the right $y$--axis. The analysis has been done by ATLAS at $\sqrt s=13$ TeV with 36 fb$^{-1}$ data \cite{ATLAS:2018vvx}. }
\label{Fig:H2port-ATLAS}
\vspace*{-1mm}
\end{figure}

As an illustration, we show in Fig.~\ref{Fig:H2port-ATLAS} the 95\%CL observed and expected exclusion limits for the Type II 2HD+a model as a function of the DM mass $m_\chi$, for $M_H\!=\!M_{H^\pm}\!=\!M_A\!=\!600$ GeV, $\tb\!=\!1$, $M_a\!=\!250$ GeV, $\sin\theta\!=\!0.35$ and a unit coupling $g_\chi$~\cite{ATLAS:2018vvx}. The limits are obtained from searches for missing $E_T$ accompanied by a Higgs decaying into $b\bar b$ or $\gamma\gamma$, or by a $Z$ boson decaying into lepton or quark pairs; they are expressed in terms of the ratio of the excluded cross section to the nominal one. The relic density constraint $\Omega h^2 \!= \! 0.12$ is shown by the long--dashed blue line and described by the right $y$--axis. The two valleys at $m_\chi \! \approx\! 125$ GeV and $300$ GeV correspond to the $a$-- and $A$--pole regions, where the relic density is obtained through annihilation $\chi \chi \! \to\! a,A \!\to$ SM particles, and the plateau around $m_\chi\! \approx\! 200$ GeV to the increase of the annihilation rate close to the $ha$ and $t\bar t$ thresholds. For $m_\chi \gsim \frac12 M_a$, the points leading to the correct $\Omega h^2$ are not constrained. The ATLAS collaboration has since combined its searches with the full Run~II data in this model, significantly extending the excluded regions of the $[M_a,M_A]$ and $[M_a,\tb]$ planes~\cite{ATLAS:2023ild}.

\begin{figure}[!h]
\vspace*{-1mm}
\centerline{
\includegraphics[width=4cm,height=5cm]{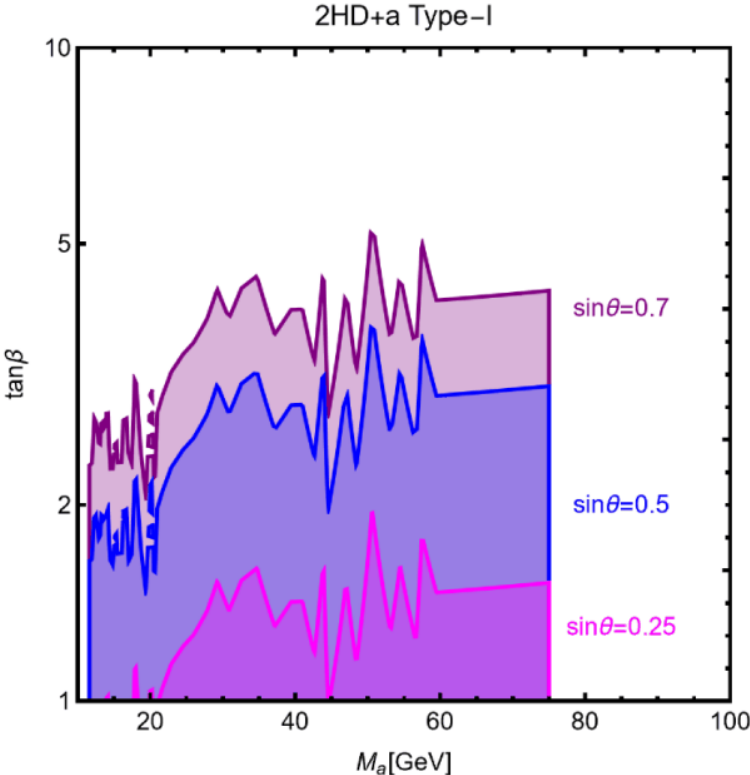}
\includegraphics[width=4cm,height=5cm]{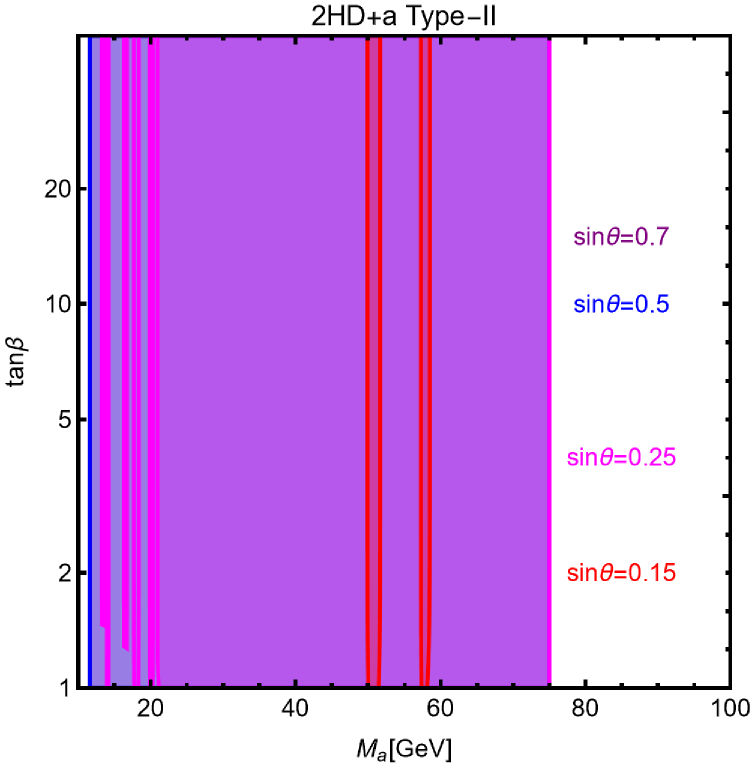}
\includegraphics[width=4cm,height=5cm]{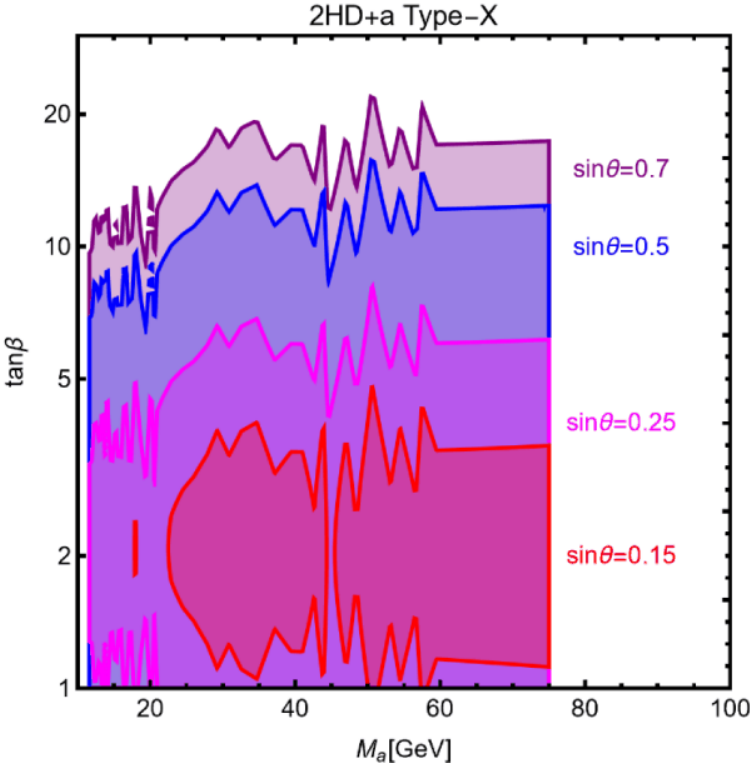}
\includegraphics[width=4cm,height=5cm]{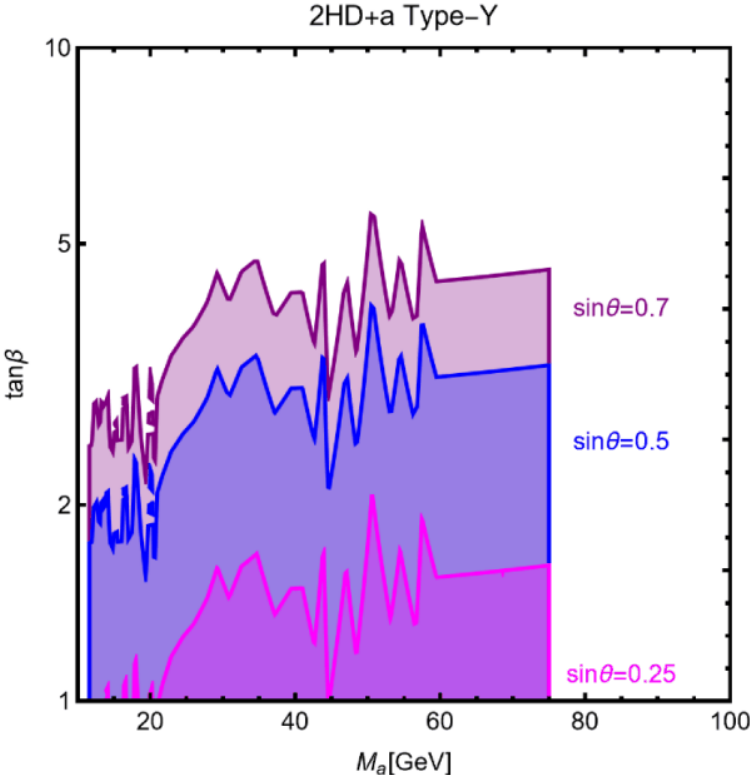}
}
\vspace*{-1mm}
\caption{Regions of the $[M_a,\tb]$ plane excluded by the LHC searches for $gg,b\bar b\to a\to\mu^+\mu^-$ in the 2HD+a model for the Type I (upper left), Type II (upper right), Type X (lower left) and Type Y (lower right) Yukawa configurations, for several values of $\sin\theta$~\cite{Arcadi:2022lpp}.}
\label{fig:2HDa-mumu}
\vspace*{-1mm}
\end{figure}

Since the light pseudoscalar $a$ couples to fermions through its mixing with $A$, it can also be searched for directly in its production in gluon fusion and in association with $b$ quarks, followed by the clean decay $a\to\mu^+\mu^-$. The regions of the $[M_a,\tb]$ plane excluded by the LHC searches in this channel are shown in Fig.~\ref{fig:2HDa-mumu} for the four types of Yukawa couplings and several values of $\sin\theta$~\cite{Arcadi:2022lpp}: in Types I and Y (flipped), in which the $a$ couplings to muons scale like $\cot\beta$, only the region of low $\tb$ values, up to about 3--5 for $\sin\theta=0.7$, is excluded; in Type II, the whole range of $\tb$ values is excluded for $M_a\lsim75$ GeV and $\sin\theta\gsim0.15$; in Type X, the exclusion extends to higher $\tb$ values. A light is further constrained by the searches for the exotic decays $h\! \to \! aa$ discussed in \S ~\ref{sec:2.1.2} and~\ref{sec:NMSSM-searches}, and the model can accommodate the excesses at 95, 152 and 650 GeV, as well as a pseudoscalar contribution to the $t\bar t$ excess near threshold, as discussed in Ref.~\cite{Arcadi:2025excesses} and in \S\ref{sec:NMSSM-searches}.

\begin{figure}[!h]
\centering
\begin{minipage}[c]{0.48\textwidth}\centering\includegraphics[width=\textwidth]{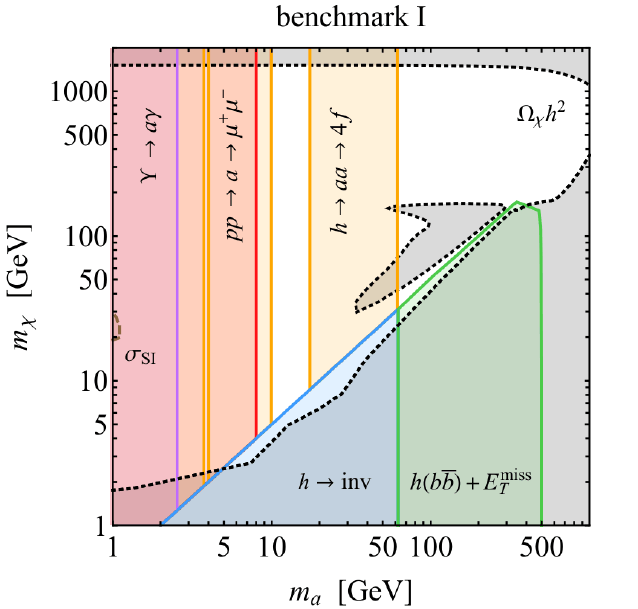}\end{minipage}\hfill
\begin{minipage}[c]{0.48\textwidth}\centering\includegraphics[width=\textwidth]{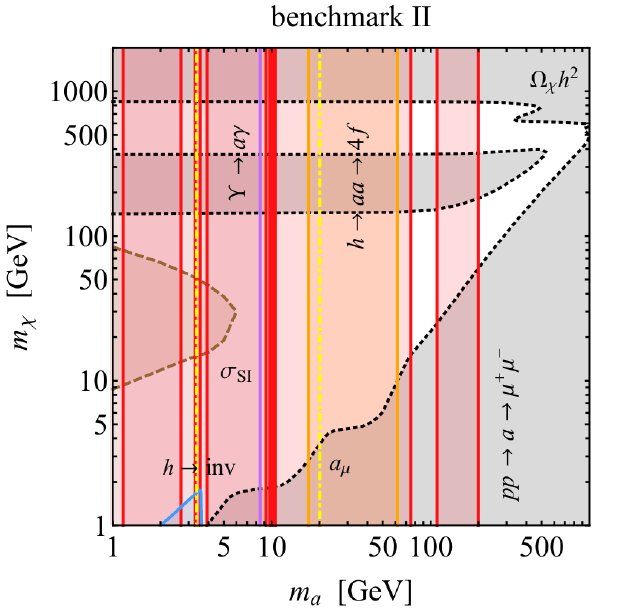}\end{minipage}
\vspace*{-2mm}    
\caption{Constraints in the $[M_a,m_\chi]$ plane for benchmark~I (left) and benchmark~II (right) of the 2HD+a model: combined bound from the $h\! \to\! aa\to \! 4f$ searches, LHC dimuon searches, dimuon searches in radiative $\Upsilon$ decays, invisible Higgs decays and the $h+E_T^{\rm miss}$ signature in the $h\to b\bar b$ channel; the black dotted contours give the correct DM relic density while DM is overabundant in the gray areas~\cite{Argyropoulos:2022ezr}.}
\label{fig:2HDa-Haisch}
\vspace*{-3mm}    
\end{figure}

A detailed study of the constraints from the exotic decays $h\to aa\to4f$ and from the direct production $pp\!\to\! a\! \to\! \mu^+\mu^-$ on the 2HD+a model has been performed in Ref.~\cite{Argyropoulos:2022ezr}, for two benchmark scenarios: I with $M_A\!=\!1.2$ TeV, $\tb\!=\!1$, $\sin\theta\!=\!0.35$, $\lambda_3\!=\!3$ and a DM Yukawa coupling $y_\chi\!=\!1$, and II with $M_A\!=\!1$ TeV, $\tb\!=\!40$, $\sin\theta\!=\!0.7$, $\lambda_3\!=\!8$ and $y_\chi\!=\!0.1$, the latter being able to accommodate the anomaly of the muon anomalous magnetic moment of the time. The resulting constraints in the $[M_a,m_\chi]$ plane are shown in Fig.~\ref{fig:2HDa-Haisch}: the combined bounds from the $h \! \to \! aa\to4f$ searches and from the dimuon searches at the LHC exclude the region of light pseudoscalars, complemented by the dimuon searches in radiative $\Upsilon$ decays at low masses, while the searches for invisible Higgs decays and the $h+E_T^{\rm miss}$ signature constrain the region of light DM particles. These collider constraints are compared with the regions in which the correct DM relic density is obtained and with the direct detection limits, illustrating the complementarity between the LHC searches and the astroparticle probes, as it will be discussed in some details in \S~\ref{sec:2.4}.

A final comment should be devoted to the observed excesses of events  discussed earlier.  This issue has been addressed in Ref.~\cite{Arcadi:2025excesses} and, in particular the excesses at 650 GeV and 95 GeV can be easily explained in the 2HD+a. In fact, one can have a simultaneous description of the two by means of the  $pp \rightarrow X \rightarrow Y(\rightarrow \bar b b) h (\rightarrow \gamma \gamma)$ process. Within the  2HD+a setup, the $X$ and $Y$ states are interpreted as being the $A$ and $a$ states. A parameter scan has been performed in the four Yukawa coupling configurations, fixing $M_A=650\,\mbox{GeV}$ and $M_a=95\,\mbox{GeV}$, to select the points that favor this interpretation while satisfying all constraints form LHC and precision experiments. 

\begin{figure}[!h] 
\vspace*{-1mm}
    \centerline{
    \includegraphics[width=0.45\linewidth]{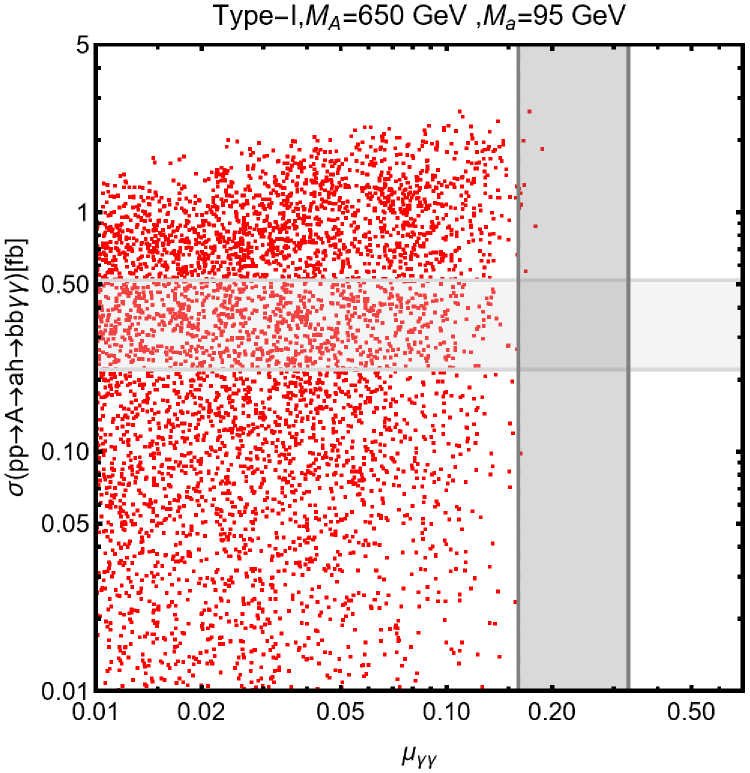}~~~
    \includegraphics[width=0.45\linewidth]{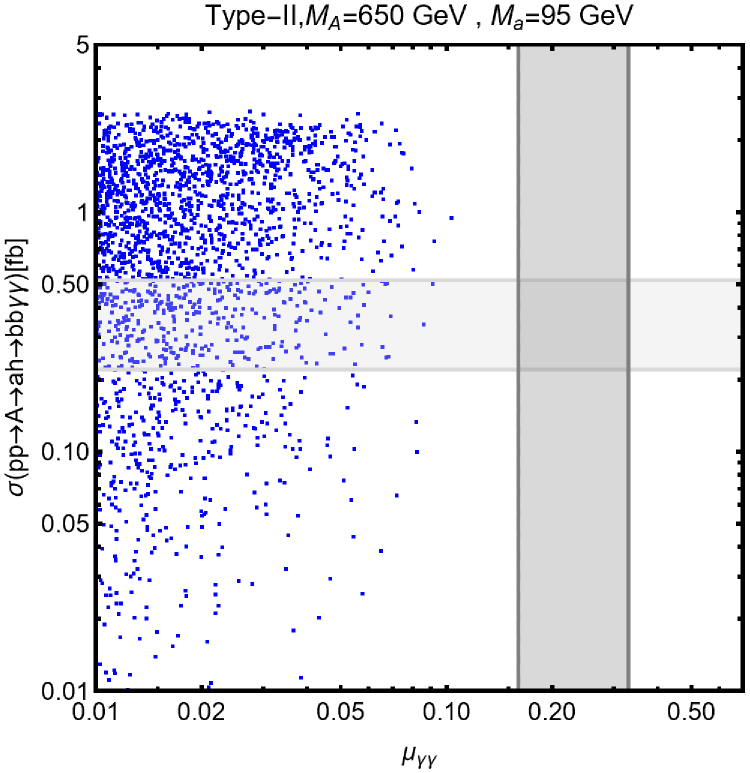}
}

    \caption[]{Parameter scan of the 2HD+a model with $M_A=650$ GeV and $M_a=95$ GeV in the Type I (left) and Type II (right) configurations; the $x$-axis is for the $a\to \gamma\gamma$ signal strength and the $y$-axis is for $\sigma(pp \! \rightarrow \! A\! \rightarrow \! a(\rightarrow \bar b b) h (\rightarrow \gamma \gamma)$. The gray bands represent the values of the observables corresponding to the experimental excesses within  $2\sigma$; from \cite{Arcadi:2025excesses}}
    \label{fig:p650fit}
\vspace*{-3mm}
\end{figure}

The outcome is shown in  Fig.~\ref{fig:p650fit} in the Type I and Type II scenarios (the results are basically the same in, respectively, the Type X and Y scenarios). As can be seen, while it is difficult to fit simultaneously the two excesses in the Type II case, the main reason being the limit on $M_{H^\pm}$ from flavor physics which is taken to be 800 GeV in the analysis, but   a few points make it in the Type I scenario.  
 
\clearpage
\subsubsection{The 2HDM plus a complex singlet}
\label{sec:2.3.3}

 If the singlet field is complex, $\Phi_S=(v_S+\rho_S+i\chi)/\sqrt2$, it contains both a CP--even and a CP--odd component, and the Higgs spectrum depends on the symmetries imposed on the singlet sector. In the most general case, the real and imaginary parts of the singlet both mix with the corresponding components of the doublets, and the spectrum contains three CP--even Higgs bosons, two CP--odd states $A_{1,2}$ and a pair of charged Higgs bosons. This is the structure of the Higgs sector of the NMSSM discussed in \S\ref{sec:NMSSM}, but without the supersymmetric relations among the parameters; models of this type, sometimes called the 2HDM+S~\cite{Baum:2018zhf}, provide in particular a light singlet--like pseudoscalar $A_1$ with suppressed couplings to SM particles, leading to exotic decays such as $h\to A_1A_1$ and to signatures like $H\to hA_1$ or $A_2\to ZH_1$. The 2HD+a model discussed in the previous subsection can be seen as a limiting case of this framework, in which the singlet CP--even component is decoupled. A complex singlet also allows for explicit or spontaneous CP violation in the scalar sector, which, together with a strong first--order electroweak phase transition, is required for electroweak baryogenesis, as will be discussed later in this review.

\underline{The S2HDM and pseudo--Nambu--Goldstone dark matter}. 

A particularly well motivated case is that in which the singlet sector respects a global U(1) symmetry, $\Phi_S\to e^{i\theta}\Phi_S$, that is softly broken by a quadratic term. The scalar potential of this model, called the S2HDM, reads~\cite{Biekotter:2021ovi,Biekotter:2022bxp}
\beq
V=V_{\rm 2HDM}+\mu_S^2|\Phi_S|^2-\textstyle{\frac14}\mu_\chi^2\left(\Phi_S^2+\Phi_S^{*2}\right)+\textstyle{\frac12}\lambda_6|\Phi_S|^4+\lambda_7(\Phi_1^\dagger\Phi_1)|\Phi_S|^2+\lambda_8(\Phi_2^\dagger\Phi_2)|\Phi_S|^2\, ,
\label{eq:S2HDM-V}
\eeq
where $V_{\rm 2HDM}$ is again the potential of eq.~(\ref{eq:scalar_potential}), and all parameters are real. After EWSB, the doublets and the CP--even component of the singlet acquire vevs, and the three CP--even fields $\rho_1$, $\rho_2$ and $\rho_S$ mix as in the N2HDM, through a matrix of the form of eq.~(\ref{eq:N2HDM-R}), giving the states $H_{1,2,3}$. The charged and CP--odd doublet sectors are those of the 2HDM. The imaginary part of the singlet, $\chi$, does not mix with the other fields: it is the Goldstone boson of the spontaneously broken U(1) symmetry, and the soft breaking term $\mu_\chi^2$ gives it a mass $m_\chi=\mu_\chi$. The remaining symmetry $\Phi_S\to\Phi_S^*$ makes $\chi$ stable,and a pseudo--Nambu--Goldstone (pNG) DM candidate~\cite{Gross:2017dan}. The model is described by the parameters
\bea
M_{H_1}\, ,\ M_{H_2}\, ,\ M_{H_3}\, ,\ M_A\, ,\ M_{H^\pm}\, ,\ m_\chi\, ,\ \alpha_{1,2,3}\, ,\ \tb\, ,\ M^2={\mu_{12}^2/(s_\beta c_\beta)}\, ,\ v_S\, ,
\label{eq:S2HDM-par}
\eea
in addition to $v$, and by the type of Yukawa couplings, the four  2HDM types being possible.

The pNG nature of the DM particle has an important consequence: since the interactions of $\chi$ with the CP--even states derive from the U(1)--symmetric potential, the amplitude for the elastic scattering of $\chi$ on nucleons through the $t$--channel exchange of the CP--even Higgs bosons vanishes in the limit of zero momentum transfer, as a result of a cancellation between the contributions of the different states~\cite{Gross:2017dan}. The tree--level cross section is thus far below the sensitivity of direct detection experiments, which allows the DM particle to have sizable couplings to the Higgs bosons, and thus the correct relic density through standard thermal freeze--out, without being excluded by these experiments. Non--vanishing cross sections arise at the one--loop level, as a result of the soft breaking of the symmetry; they are typically below the present limits, but can be within the reach of future direct detection experiments~\cite{Biekotter:2022bxp}. In the S2HDM, the second doublet allows the pNG DM framework to be embedded in a model with a richer Higgs sector, which can address other questions such as the stability of the electroweak vacuum or a strong first--order phase transition.

In the minimal pNG DM model and in the S2HDM with natural flavor conservation, there are no additional sources of CP violation, which are required, together with a strong first--order electroweak phase transition, for electroweak baryogenesis. In the cS2HDM~\cite{Biekotter:2025cs2hdm}, the potential of eq.~(\ref{eq:S2HDM-V}) is generalized to include complex parameters, and the $Z_2$ symmetry of the Yukawa sector is replaced by the assumption of flavor alignment, which suppresses flavor--changing neutral currents while allowing for new CP--violating phases in the Yukawa sector. The neutral Higgs sector then contains four neutral states with mixed CP properties and the pNG DM candidate, and CP--violating interactions of the Higgs bosons are possible even in the alignment limit, in which the observed Higgs boson has SM--like couplings. The model can thus simultaneously accommodate a pNG DM candidate with standard thermal freeze--out, suppressed direct detection rates, and the ingredients of electroweak baryogenesis, the second doublet allowing for a strong first--order phase transition through sizable thermal and radiative corrections to the effective potential~\cite{Biekotter:2025cs2hdm}.

\underline{Constraints and phenomenology at the LHC}. 

The theoretical constraints are similar to those of the N2HDM: boundedness from below, perturbative unitarity and a the global minimum of the potential~\cite{Biekotter:2021ovi}. The experimental constraints include those of the 2HDM and N2HDM, the Higgs measurements, the searches for additional Higgs bosons, and the electroweak precision observables, to which constraints from the dark sector are added: the DM relic abundance, the direct and indirect detection limits. For light DM, $m_\chi\lsim\frac12M_h$, the strongest constraint comes from the LHC limit on the invisible $h$ decays discussed before: even a singlet component of $h$ of a few percent is excluded for $m_\chi\lsim62$ GeV, as the invisible decay $h\to\chi\chi$ then modifies the visible rates~\cite{Biekotter:2025cs2hdm}. In the CP--violating cS2HDM, the electric dipole moment of the electron provides an additional strong constraint on the new CP--violating phases, which nevertheless leaves room for sizable phases in the alignment limit. Numerical tools for these analyses have been made public~\cite{Biekotter:2025cs2hdm}.

 The collider phenomenology of the (c)S2HDM combines that of the N2HDM, with three CP--even (or CP--mixed) states, Higgs--to--Higgs decays and resonant Higgs pair production, with signatures of the dark sector. The additional Higgs can decay into DM pairs, $H_i\to\chi\chi$, which leads to final states with large missing $E_T$ accompanied by jets, a $Z$ or a HIggs boson, the mono--jet, mono--$Z$ and mono--Higgs signatures discussed before for the 2HD+a model. The model has therefore been proposed as a benchmark for LHC DM searches, complementary to the 2HD+a model used during Run~II, with the additional motivation of a common explanation of DM and of the baryon asymmetry of the universe~\cite{Biekotter:2025cs2hdm}. The searches for $A\to ZH_i$ with $H_i$ decaying into $t\bar t$ or $b\bar b$, which probe the large mass splittings required for a strong first--order phase transition, to be discussed later, and the measurements of the CP properties and Higgs couplings discussed in \S1, are further probes of the model.

\begin{figure}[!h]
\vspace*{-3mm}    
\centering
\begin{minipage}[c]{0.52\textwidth}\centering\includegraphics[width=\textwidth]{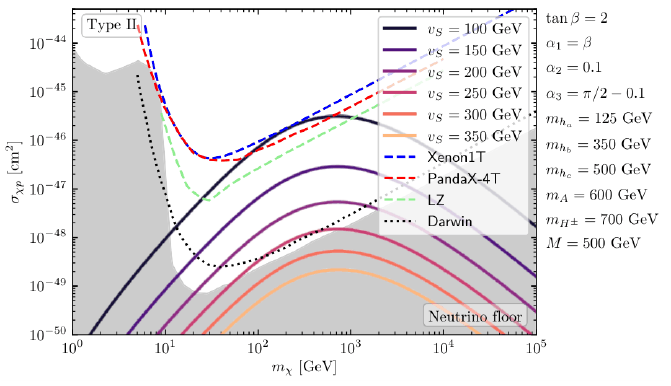}\end{minipage}\hfill
\begin{minipage}[c]{0.45\textwidth}\centering\includegraphics[width=\textwidth]{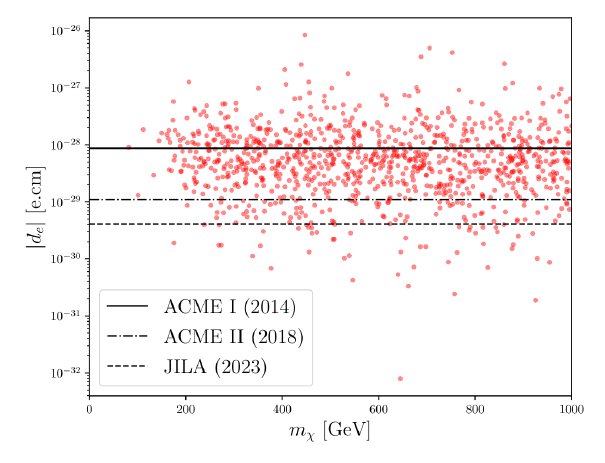}\end{minipage}
\vspace*{-5mm}    
\caption{Left: one--loop DM--proton cross section in the S2HDM as a function of the DM mass for various values of $v_S$ in a Type II scenario, compared with the limits from XENON1T, PandaX--4T and LZ and with the projected DARWIN sensitivity~\cite{Biekotter:2022bxp}. Right: electron EDM as a function of the DM mass in a scan of the cS2HDM parameter space, with the ACME and JILA experimental limits~\cite{Biekotter:2025cs2hdm}.}
\label{fig:S2HDM}
\vspace*{-5mm}    
\end{figure}

 The suppression of the DM--nucleon scattering in the S2HDM is illustrated in Fig.~\ref{fig:S2HDM} (left), which shows the one--loop spin--independent DM--proton cross section as a function of the DM mass for various values of the singlet vev $v_S$ in a Type II  scenario, compared with the limits of the XENON1T, PandaX--4T and LZ experiments and the projected sensitivity of DARWIN, as well as with the neutrino floor: the cross sections are below the present limits and, for the smallest values of $v_S$, close to the future sensitivities~\cite{Biekotter:2022bxp}. The right panel shows, for the CP--violating cS2HDM, the electron EDM predicted in a scan of the parameter space as a function of the DM mass, compared with the ACME and JILA limits: a large fraction of the points with sizable CP--violating phases satisfies the present bound, which nevertheless provides an important constraint on the model~\cite{Biekotter:2025cs2hdm}.

To our knowledge, no dedicated LHC search has been performed specifically for the (c)S2HDM, but the model is constrained by those discussed for the N2HDM and 2HD+a: searches for the heavy doublet--like states in standard channels and in the $X\to YH$ channel, the $h$ coupling measurements which limits its singlet admixture, and the limit on its invisible decays, which is most constraining for $m_\chi<\frac12M_h$. Mono--$X$ searches, interpreted so far in the 2HD+a model, could be reinterpreted in this model, which has therefore been proposed as a new benchmark for LHC DM searches~\cite{Biekotter:2025cs2hdm}.

\begin{figure}[!h]
\centering
\vspace*{-5mm}    
\begin{minipage}[c]{0.4\textwidth}\centering\includegraphics[width=\textwidth]{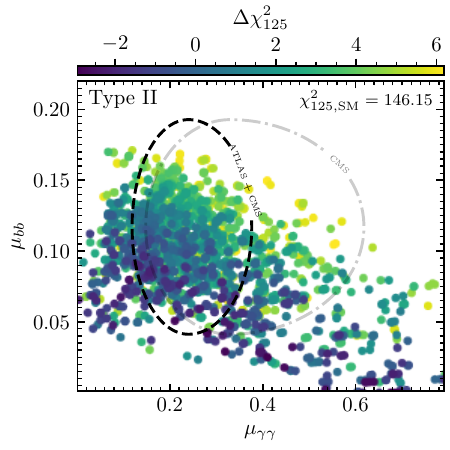}\end{minipage}\hspace*{8mm}
\begin{minipage}[c]{0.4\textwidth}\centering\includegraphics[width=\textwidth]{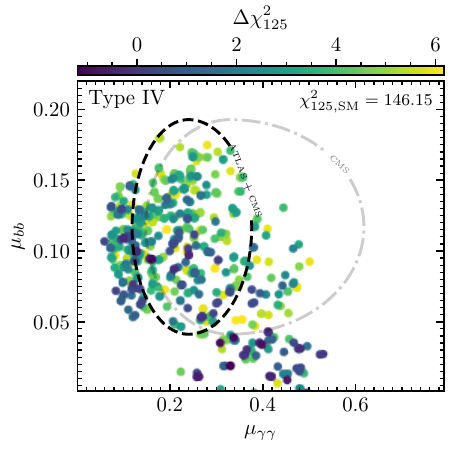}\end{minipage}
\vspace*{-3mm}    
\caption{S2HDM parameter points passing all constraints in the $[\mu_{\gamma\gamma},\mu_{b\bar b}]$ plane of the 95 GeV state for the Type II  and IV models; the color code indicates the value of $\Delta\chi^2_{125}$ from the fit of $h$ properties and the black dashed lines  the signal strengths of the excesses~\cite{Biekotter:2023oen}.}
\label{fig:S2HDM-95}
\vspace*{-14mm}    
\end{figure}

In addition, like the N2HDM and NMSSM, the S2HDM can accommodate the excesses observed near 95 GeV discussed in \S\ref{sec:NMSSM-searches}, with the lightest, singlet--like, CP--even $H_1$ at 95 GeV and the second state $H_2$ identified with the observed Higgs~\cite{Biekotter:2023jld,Biekotter:2023oen}. In the Yukawa Types II and IV (the latter being the flipped), models the diphoton and the LEP $b\bar b$ excesses can be described simultaneously, while the $\tau\tau$ excess can only be accommodated at the $1\sigma$ level in Type IV, in which the $\tau$ couplings are suppressed. This is shown in Fig.~\ref{fig:S2HDM-95}, where the S2HDM points passing all the constraints are displayed in the $[\mu_{\gamma\gamma},\mu_{b\bar b}]$ plane, the color code indicating the compatibility of the second state with the 125 GeV Higgs measurements; the black dashed lines indicate the measured signal strengths of the excesses~\cite{Biekotter:2023oen}. 

\subsection{Higgs bosons and dark matter}
\label{sec:HiggsDM}

The extended Higgs sectors discussed in this chapter offer many possibilities to connect the Higgs sector with the DM of the universe, the Higgs bosons acting as mediators between the DM particle and the SM particles, or the DM particle being itself a component of the Higgs sector. Some aspects have been already discussed or alluded to. In this subsection, we summarize the main scenarios, first those of the 2HDM in which the DM candidate is a new fermion or the neutral component of an inert doublet, and then those of the 2HDM extended by a singlet, in which the singlet field either is the DM particle or mediates its interactions. More details can be found in a review discussing Higgs portals to DM~\cite{DMreview}.\vspace*{-3mm}

\subsubsection{The 2HDM and a dark matter sector}
\label{sec:2.5.3}

In the 2HDM, a DM candidate can be introduced without additional singlet Higgs fields, either by adding a new sector of fermions coupled to the Higgs doublets, or by making one of the two doublets inert. The three main scenarios, the inert doublet model and the extensions by a singlet--doublet fermion sector or by a vector--like family of fermions, have been discussed in detail in our DM review~\cite{DMreview}, to which we refer for all details; they are briefly summarized below.

\noindent \underline{The inert Higgs doublet model}. The inert doublet model~\cite{Deshpande:1977rw,LopezHonorez:2006gr,Barbieri:2006dq2,Ma:2006km,Arhrib:2013ela,Goudelis:2013uca,Belyaev:2016lok} is the simplest extension in which the second doublet itself provides the DM candidate. The doublet $\Phi'$ is odd under an exact $Z_2$ symmetry, while all SM fields are even; it does not acquire a vev and does not couple to fermions, so that the first doublet is the SM one and the observed Higgs boson is exactly SM--like at tree level. The inert doublet contains a CP--even state $H$, a CP--odd state $A$ and a pair of charged states $H^\pm$, the lightest neutral one, chosen to be $H$, being the DM particle. The model depends on the three masses $M_H$, $M_A$, $M_{H^\pm}$, and two quartic couplings, the self--coupling $\lambda_2$ of the inert doublet and the coupling $\lambda_L=\frac12(\lambda_3+\lambda_4+\lambda_5)$ that controls the interaction of the DM pair with the SM Higgs boson. 

The constraints are the stability of the electroweak vacuum and perturbative unitarity, the electroweak precision data, which constrain the mass splittings among the inert states, the invisible $Z$ width, which requires $M_H+M_A\gsim M_Z$, and the LEP2 searches, which require $M_{H^\pm}\gsim70$--90 GeV and exclude the region $M_A\lsim100$ GeV, $M_H\lsim80$ GeV for sizable mass splittings~\cite{Pierce:2007ut}. The DM annihilates through the $s$--channel Higgs exchange controlled by $\lambda_L$, into gauge boson pairs through gauge interactions, and through coannihilation with the $A$ and $H^\pm$ states. The correct relic density is obtained in two regimes: a low mass region, $M_H\approx55$--75 GeV, near the Higgs resonance and below the $WW$ threshold, and a high mass region, $M_H\gsim500$ GeV, in which the inert states must be almost degenerate so that the annihilation into gauge bosons is not too efficient~\cite{DMreview}. The spin--independent DM--nucleon scattering is mediated by the Higgs boson and is proportional to $\lambda_L^2$, which is thus constrained by direct detection, while for $M_H<\frac12M_h$ the invisible Higgs decay $h\to HH$ constrains the same coupling. At the LHC, the inert states can be produced in pairs through gauge interactions, leading to final states with leptons, jets and missing transverse energy, for instance $q\bar q\to Z^*\to HA\to HHZ^{(*)}\to\ell^+\ell^-+E\!\!\!/_T$, and the corresponding searches exclude parts of the low mass region. The charged inert states also contribute to the $h\to\gamma\gamma$ loop, whose measured rate constrains their couplings to the Higgs boson~\cite{Arhrib:2012ia}.

\noindent \underline{The vector--like family extension}. A complete vector--like family of fermions, with leptons and possibly quarks, can be coupled to the two Higgs doublets, the lightest vector--like neutrino being the DM candidate~\cite{DMreview}. Two setups can be considered: generic couplings of the vector--like leptons to both doublets, or couplings dictated by the $Z_2$ symmetry that defines the Yukawa types of the 2HDM, which is in general distinct from the symmetry ensuring the DM stability. The new Yukawa couplings are strongly constrained by the renormalization group evolution: they drive the quartic couplings of the scalar potential to negative values or to a Landau pole well below the Planck scale, the more so as additional vector--like quarks are included. They also contribute to the electroweak precision observables, but a suitable mass spectrum of the new Higgs states can compensate the contributions of the new fermions to the $S$ and $T$ parameters, so that the model remains viable in some regions of the $[M_H,M_{H^\pm}]$ plane~\cite{DMreview}. As in the previous case, the DM relic density can be obtained through annihilation into SM states or near the resonances of the heavy Higgs bosons.

\noindent \underline{The singlet--doublet fermion extension}. The singlet--doublet model, in which the SM is extended by a Majorana fermion singlet and a pair of vector--like fermion doublets with Yukawa couplings to the Higgs doublet, can be straightforwardly generalized to two Higgs doublets~\cite{Berlin:2015wwa,Arcadi:2018pfo}. The new fermions mix after electroweak symmetry breaking, and the lightest neutral mass eigenstate $N_1$, stabilized by a $Z_2$ symmetry, is the DM candidate. There are four possible assignments of the couplings of the new fermions to the doublets $\Phi_1$ and $\Phi_2$, two of which arise naturally when the $Z_2$ symmetry of the Type I or II 2HDM is extended to the new sector. The couplings of $N_1$ to the neutral Higgs states $h,H,A$ depend on $\tb$, on the mixing angles of the fermion sector and on the Yukawa couplings, and they can vanish for specific relations between the parameters, the so--called blind spots, in which the spin--independent DM--nucleon scattering is suppressed. Compared to the SM case, the additional Higgs states open new annihilation channels and $s$--channel resonances, $m_{N_1}\approx\frac12M_{H,A}$, and the pseudoscalar exchange contributes to the annihilation without affecting the spin--independent scattering. The impact of the new fermions on the Higgs sector is rather modest, and the main constraints come from direct detection and from the constraints on the scalar sector discussed in \S\ref{sec:2.2}~\cite{DMreview}.

\noindent \underline{Comparison and illustrations}. In these three scenarios, the DM phenomenology is driven by the couplings of the DM particle to the Higgs states, as in the singlet extensions discussed below. In the fermionic extensions, the 2HDM states provide additional mediators and resonances, and the pseudoscalar exchange allows for efficient annihilation without spin--independent scattering, while the blind spots reduce the direct detection rates; the main constraints on these scenarios come from the scalar sector and from the renormalization group evolution. In the inert doublet model, which is a minimal and very predictive scenario, the viable regions are restricted to the Higgs resonance region and to heavy, almost degenerate, inert states, which will be further probed by the future direct detection experiments and by the searches for invisible Higgs decays and for the inert states at the HL--LHC.

\begin{figure}[!h]
\centering
\vspace*{-.2mm}
\begin{minipage}[c]{0.33\textwidth}\centering\includegraphics[width=\textwidth]{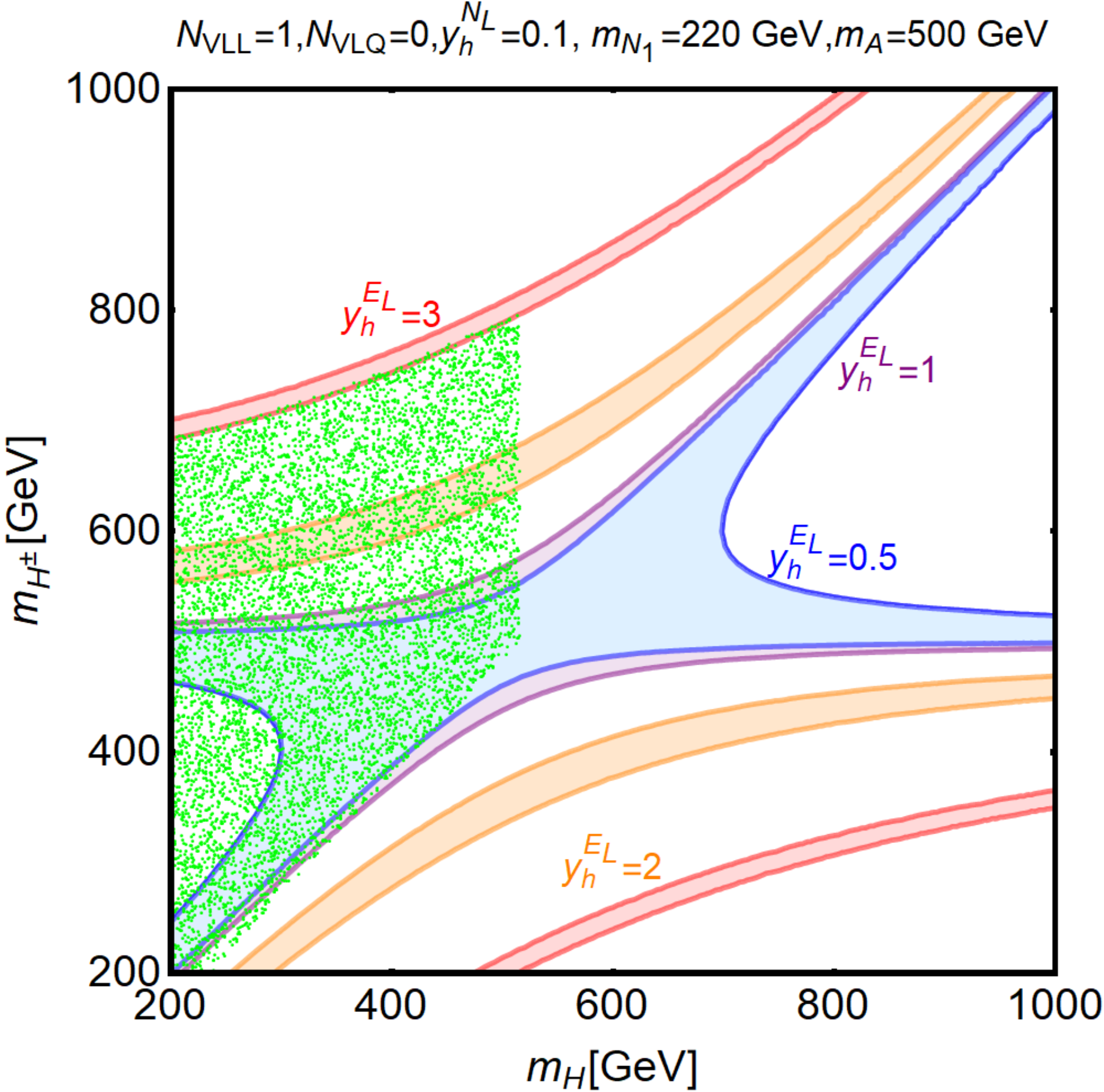}\end{minipage}\hfill
\begin{minipage}[c]{0.33\textwidth}\centering\includegraphics[width=\textwidth]{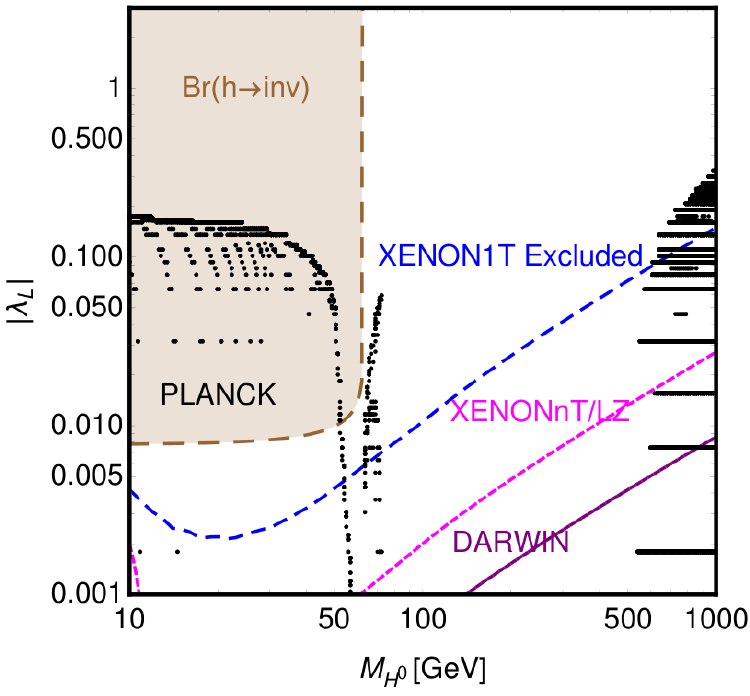}\end{minipage}
\hfill 
\begin{minipage}[c]{0.33\textwidth}\centering\includegraphics[width=\textwidth]{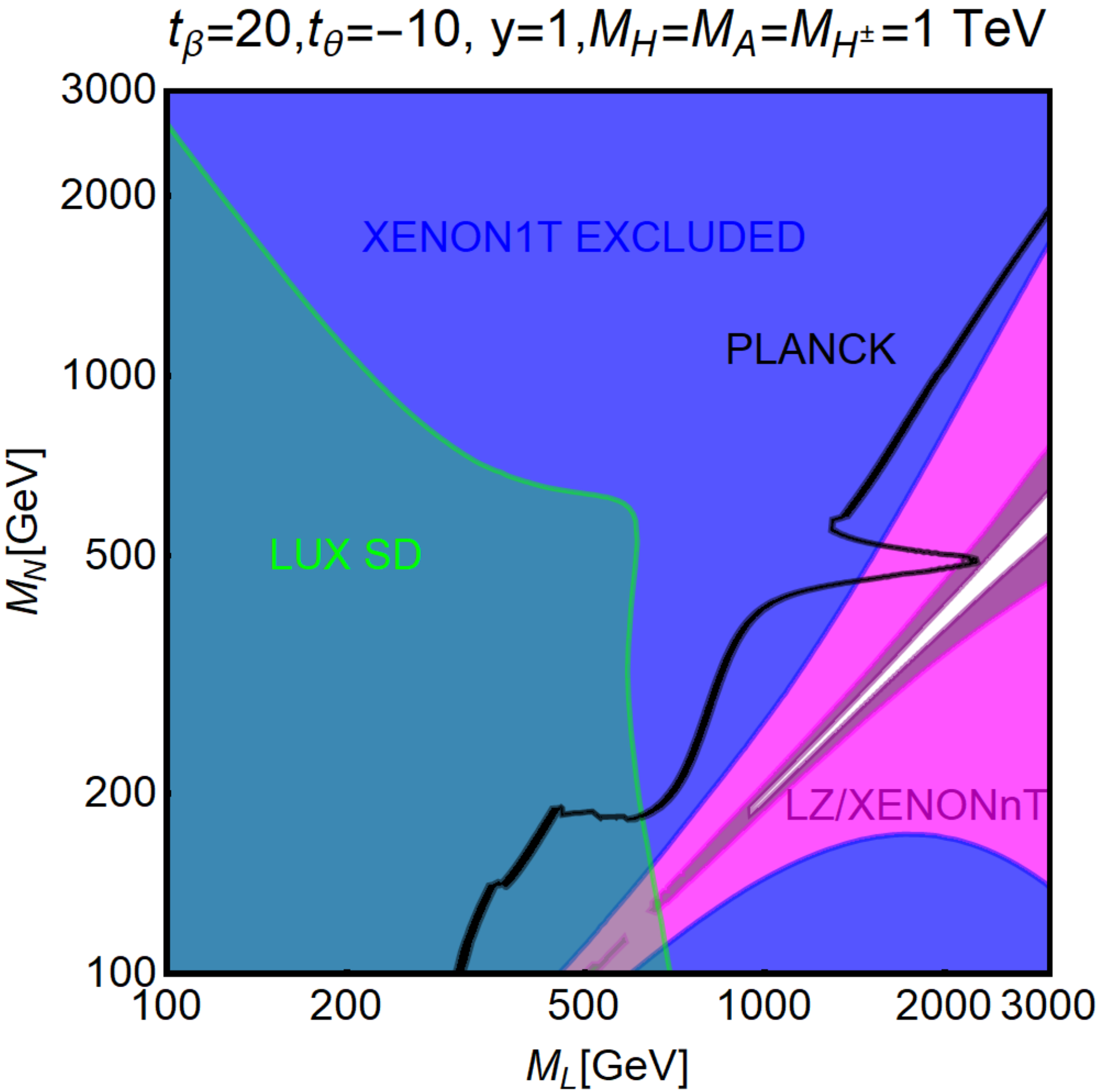}\end{minipage}
\vspace*{-.1mm}
\caption{Left: regions of the $[M_H,M_{H^\pm}]$ plane allowed by electroweak precision data in a 2HDM with a VLL family for $M_A\!=\!500$ GeV and Yukawa couplings $y\!=\!0.5,1,2,3$; the green points satisfy the theoretical constraints. Center: points of the inert doublet model passing the theoretical constraints and giving the correct relic density in the plane $[M_H,\lambda_L]$; the regions excluded by invisible Higgs decays and those excluded or to be probed by direct detection are depicted. Right: constraint in the $[M_L, M_N]$ plane of the singled–doublet DM model within a 2HDM for Higgs masses of 1 TeV and a Yukawa coupling $y=1$; the black contours are when the correct DM relic density is achieved and the colored regions are the current/projected limits/sensitivities from direct searches of spin–dependent or spin-independent DM interactions. From Ref.~\cite{DMreview}.}
\label{fig:2HDM-DMsector}
\vspace*{-6mm}
\end{figure}

A few examples from the Higgs portal to DM review~\cite{DMreview} are shown in Fig.~\ref{fig:2HDM-DMsector}. In the left panel, the regions of the $[M_H,M_{H^\pm}]$ plane allowed by the electroweak precision data are shown for a 2HDM with a vector--like lepton family, for $M_A=500$ GeV and increasing values of the Yukawa couplings of the new fermions (blue, purple, orange and red for $y=0.5,1,2$ and 3), the green points satisfying also the theoretical constraints: a suitable splitting of the heavy Higgs masses can compensate the contributions of the new fermions to the $S,T$ parameters. In the central panel, the points of the inert doublet model that pass the theoretical constraints and give the correct relic density are shown in the plane $[M_H,\lambda_L]$, together with the region excluded by the invisible Higgs decays and the present and future direct detection limits, illustrating the two viable mass regions discussed above. Finally, in the right panel of the figure, shown are the combined constraints in the $[M_L, M_N]$ plane for the singled–doublet DM model coupled to a 2HDM in the alignment limit with degenerate $H/A/H^\pm$ states with masses of 1 TeV; the other parameter values are reported on top of the figure.  The most interesting effect is the ``cusp'' corresponding to the pole at $m_{N_1} \approx  \frac12 M_A$ which allows one to evade the constraints from direct detection.  This regions will nevertheless be fully
probed by the next generation of direct detection experiments.

\subsubsection{Dark matter in the 2HDM plus singlet models}
\label{sec:2.4}

The extensions of the 2HDM by a singlet field discussed in \S\ref{sec:2.3} are among the simplest renormalizable frameworks in which a DM particle interacts with the SM particles through the exchange of Higgs bosons~\cite{Bauer:2017ota,LHCDarkMatterWorkingGroup:2018ufk,Arcadi:2022lpp}. The Higgs--portal scenarios with only the SM Higgs doublet are strongly constrained by the direct detection experiments and by the LHC limits on invisible Higgs decays, except near the Higgs resonance or for heavy DM particles  (a summary will be given in chapter~4). In the 2HDM plus singlet models, the additional Higgs states open new annihilation channels and resonances, and the structure of the couplings can suppress the DM--nucleon scattering, so that the correct relic density can be obtained over much wider regions of the parameter space. In this section, we compare the four main scenarios, which differ by the nature of the DM particle and of the portal: a scalar singlet DM with an unbroken symmetry, a fermionic DM coupled through a scalar or a pseudoscalar singlet mediator, and a pseudo--Nambu--Goldstone DM.

\underline{Scalar singlet DM}. If the real singlet of the N2HDM does not acquire a vev, the $Z_2'$ symmetry $\Phi_S\to-\Phi_S$ is unbroken and the singlet is a stable scalar DM candidate~\cite{Grzadkowski:2009iz,Drozd:2014yla,DMreview}. It couples to the two doublets through the portal couplings $\lambda_7$ and $\lambda_8$ of eq.~(\ref{eq:N2HDM-V}), and thus to the two CP--even states $h$ and $H$. It annihilates through $s$--channel $h$ and $H$ exchange into SM fermions and gauge bosons, and into pairs of Higgs bosons when kinematically allowed, and it scatters on nucleons through the $t$--channel exchange of the same states, with a spin--independent cross section at tree level. Compared to the SM Higgs portal, the presence of the $H$ state opens a second resonance, at $M_S\approx\frac12M_H$, and its contribution to the scattering amplitude can interfere destructively with that of the $h$ boson, leading to ``blind spots'' in which the direct detection rates are strongly suppressed for suitable combinations of $\lambda_7$, $\lambda_8$, $\tb$ and $M_H$. For $M_S<\frac12M_h$, the invisible decay $h\to SS$ constrains the portal couplings, as discussed in chapter~1.

\underline{Fermionic DM with a scalar or a pseudoscalar portal}. A fermionic DM particle $\chi$, singlet under the SM gauge group, cannot couple to the Higgs doublets through a renormalizable interaction, and a singlet mediator is needed. In the 2HD+S and  2HD+a models of \S~\ref{sec:2.3.2}), the DM particle couples to the CP--even or CP--odd singlet, $y_\chi S\bar\chi\chi$ or $g_\chi a_0\bar\chi i\gamma_5\chi$, which mixes with the corresponding state of the 2HDM. The two models have been adopted as the ``next generation'' simplified models for DM searches at the LHC, and they lead to very different astroparticle phenomenologies~\cite{Arcadi:2020gge,LHCDarkMatterWorkingGroup:2018ufk}.

In the 2HD+S, the exchange of the two CP--even mediators generates spin--independent DM--nucleon interactions at tree level, with an effective coupling proportional to $y_\chi\sin\theta\cos\theta \times $ $(1/M_{S_1}^2-1/M_{S_2}^2)$, where $\theta$ is the mixing angle and $S_{1,2}$ the two mass eigenstates; the corresponding cross section is within the reach of current detectors for couplings of order one, mixing angles of order 0.3, $\tb\approx1$ and mediator masses of order 1 TeV, except in regions with destructive interference between the two mediators~\cite{Arcadi:2020gge}. In contrast, all the DM annihilation channels, into SM fermions, into pairs of scalars or into scalar and gauge bosons, are $p$--wave suppressed: while the correct relic density can be obtained for suitable parameters, no signal is expected in indirect detection experiments.

In the 2HD+a model, the situation is reversed. The tree--level exchange of the pseudoscalar mediators generates a DM--nucleon interaction that is suppressed by two powers of the momentum transfer and by the nucleon spin, and is thus far below the sensitivity of the experiments. A spin--independent interaction is generated only at the one--loop level, through triangle and box diagrams involving the pseudoscalar and the other Higgs states, with cross sections that are typically close to the neutrino floor~\cite{Ipek:2014gua,Arcadi:2017wqi}. The model has thus been called ``a WIMP model at the neutrino floor''~\cite{Arcadi:2017wqi}; the regions near and below the neutrino floor, and a possible interpretation of a recoil event reported by LZ, have been discussed in Refs.~\cite{Arcadi:2026floor,Arcadi:2026LZ}. The model has also been proposed to accommodate the former $(g-2)_\mu$ and CDF $M_W$ anomalies~\cite{Arcadi:2021gmu,Arcadi:2022cdf}, which have since faded. The DM relic density is determined by the annihilation into $f\bar f$, $ha$, $hA$, $aa$, $aA$ and potentially $AA$, $HA$, $H^\pm W^\mp$, $HZ$, final states; the first two channels, dominated by $b\bar b$ and $t\bar t$ when kinematically open, have $s$--wave dominated cross sections and are thus constrained by indirect detection, in particular by the limits on $\gamma$--rays from dwarf spheroidal galaxies set by the Fermi--LAT satellite, which exclude thermal DM below about 50--100 GeV in the $b\bar b$ channel unless the annihilation is resonantly enhanced. The correct relic density is typically obtained near the $a$ and $A$ poles, $m_\chi\approx\frac12M_a$ or $\frac12M_A$, or above the $ha$ and $t\bar t$ thresholds, as illustrated in Fig.~\ref{Fig:H2port-ATLAS}~\cite{DMreview,Arcadi:2020gge}. As mentioned in the previous section, these constraints still allow regions of the parameter space in which the model also explains the LHC excesses at 95 and 650 GeV, with the correct relic density and in agreement with the direct and indirect detection limits~\cite{Arcadi:2025excesses}.

At the LHC, both models lead to resonantly enhanced mono--$Z$ and mono--$h$ signatures, through the production of the heavy states followed by $A\to Za,ha$ or $H\to ZS, hS$, with the singlet--like state decaying into DM pairs, as well as to $t\bar t \!+\!E_T$, mono--jet and four--top signatures and to heavy state decays to $t\bar t$. A comparative study with the Run~II data shows that the mono--$Z$ limits are in general the most constraining ones, while the $t\bar t$ limits are nearly independent of the mass of the singlet and mainly constrain $\tb$; the invisible decays of the observed Higgs give a lower bound of about 100 GeV on the singlet--like mass~\cite{Arcadi:2020gge}. Since the LHC is most sensitive to light DM, for which direct detection is ineffective in the pseudoscalar case, and the direct detection experiments to the heavier DM states of the scalar case, collider and astroparticle searches are largely complementary. In case of a signal, the relative rates of the mono--$Z$ and mono--$h$ signatures and their kinematical distributions would help to discriminate between the two models~\cite{Arcadi:2020gge}.

\underline{Pseudo--Nambu--Goldstone DM}. In the S2HDM and its CP--violating version discussed in \S\ref{sec:2.3.3}, the DM particle is the imaginary part of the complex singlet. Its couplings to the CP--even states derive from a U(1) symmetric potential, so that the tree--level DM--nucleon scattering amplitude vanishes at zero momentum transfer, while the annihilation cross sections are those of a standard Higgs portal, with $s$--wave annihilation into $b\bar b$, $W^+W^-$, $ZZ$ and pairs of Higgs bosons~\cite{Gross:2017dan,Biekotter:2022bxp}. The model thus combines the advantages of the two previous cases: a thermal relic density is obtained with sizable portal couplings, without being in conflict with direct detection, the one--loop cross sections being typically below the present limits but within the reach of future experiments~\cite{Biekotter:2022bxp}. The strongest constraints come from the LHC limits on the invisible $h$ width for $m_\chi<\frac12M_h$, from indirect detection for light DM, and, in the cS2HDM, from the electric dipole moment of the electron~\cite{Biekotter:2025cs2hdm}.

\underline{Comparison of the various scenarios}. The main features of the four scenarios are summarized in Table~\ref{tab:DM-2HDMS}. The scalar portals, with a scalar or a fermionic DM coupled through a CP--even mediator, are mainly probed by direct detection, which already excludes large parts of their parameter space; the pseudoscalar portal is mainly probed by indirect detection and by LHC, direct detection being effective only at one--loop; and the pNG DM is probed mostly by invisible Higgs decays and indirect detection, being naturally hidden from direct detection. In all cases, the searches for the additional Higgs bosons at the LHC, in particular in the $A\to Za,  ZH_i$ and $t\bar t$ channels and in mono--$X$ final states, provide a complementary probe, and the future direct detection experiments approaching the neutrino floor, together with HL-LHC, will cover a large part of the parameter space of these models.

\begin{table}[!h]
\vspace*{.1cm}
\centering
\renewcommand{\arraystretch}{1.4}
\resizebox{\textwidth}{!}{
\begin{tabular}{|l|c|c|c|c|}\hline
 & scalar singlet DM & 2HDM+S & 2HD+a (2HDM+PS) & pNG DM (S2HDM) \\ \hline
DM particle & real scalar $S$ & Dirac/Majorana $\chi$ & Dirac/Majorana $\chi$ & imaginary part of $\Phi_S$ \\
portal & $\lambda_{7,8}$, via $h,H$ & CP--even mediators $S_{1,2}$ & CP--odd mediators $a,A$ & $H_{1,2,3}$, U(1) structure \\
annihilation & $s$--wave & $p$--wave & $s$--wave ($f\bar f$, $ha$) & $s$--wave \\
direct detection & SI, tree level & SI, tree level & momentum suppressed; & vanishing at tree level \\
& & SI, tree level & SI at one loop & one loop induced \\
indirect detection & yes & suppressed & strong (Fermi--LAT, $b\bar b$) & yes \\
main LHC probes & $h\!, H \to\! SS$ & mono-$Z/h$, $t\bar t$ & mono--$Z/h$, $t\bar t$, $h\!\to\! aa$ & mono--$X$, $A\to Z H_i$ \\ \hline
\end{tabular}}
\caption{Comparison of the DM phenomenology of the 2HDM plus singlet scenarios~\cite{DMreview,Arcadi:2020gge,Biekotter:2022bxp,Biekotter:2025cs2hdm}. Note that all models involve $h\to\chi\chi$ decays. }
\label{tab:DM-2HDMS}
\vspace*{-.15cm}
\end{table}

\begin{figure}[!h]
\centering
\vspace*{-.7cm}
\begin{minipage}[c]{0.99\textwidth}\centering\includegraphics[width=\textwidth]{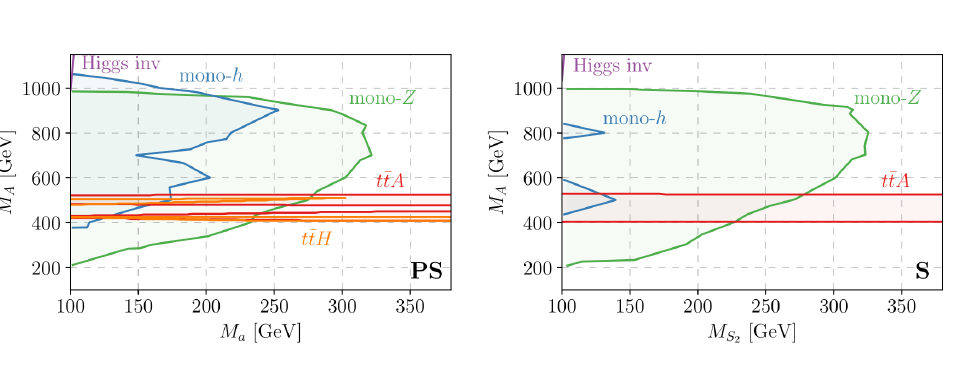}\end{minipage}
\vspace*{-.3cm}
\caption{Overview of the $2\sigma$ exclusion limits from mono--$h$, mono--$Z$, $t\bar t$ resonance and invisible Higgs decay searches in the plane of the mediator mass and $M_A$ for the 2HDM plus pseudoscalar (left) and plus scalar (right) models with $\tb=1$~\cite{Arcadi:2020gge}.}
\label{fig:2HDMS-LHC}
\vspace*{-.1cm}
\end{figure}

\begin{figure}[!h]
\vspace*{-.1cm}
\centerline{
\includegraphics[width=5.2cm,height=7cm]{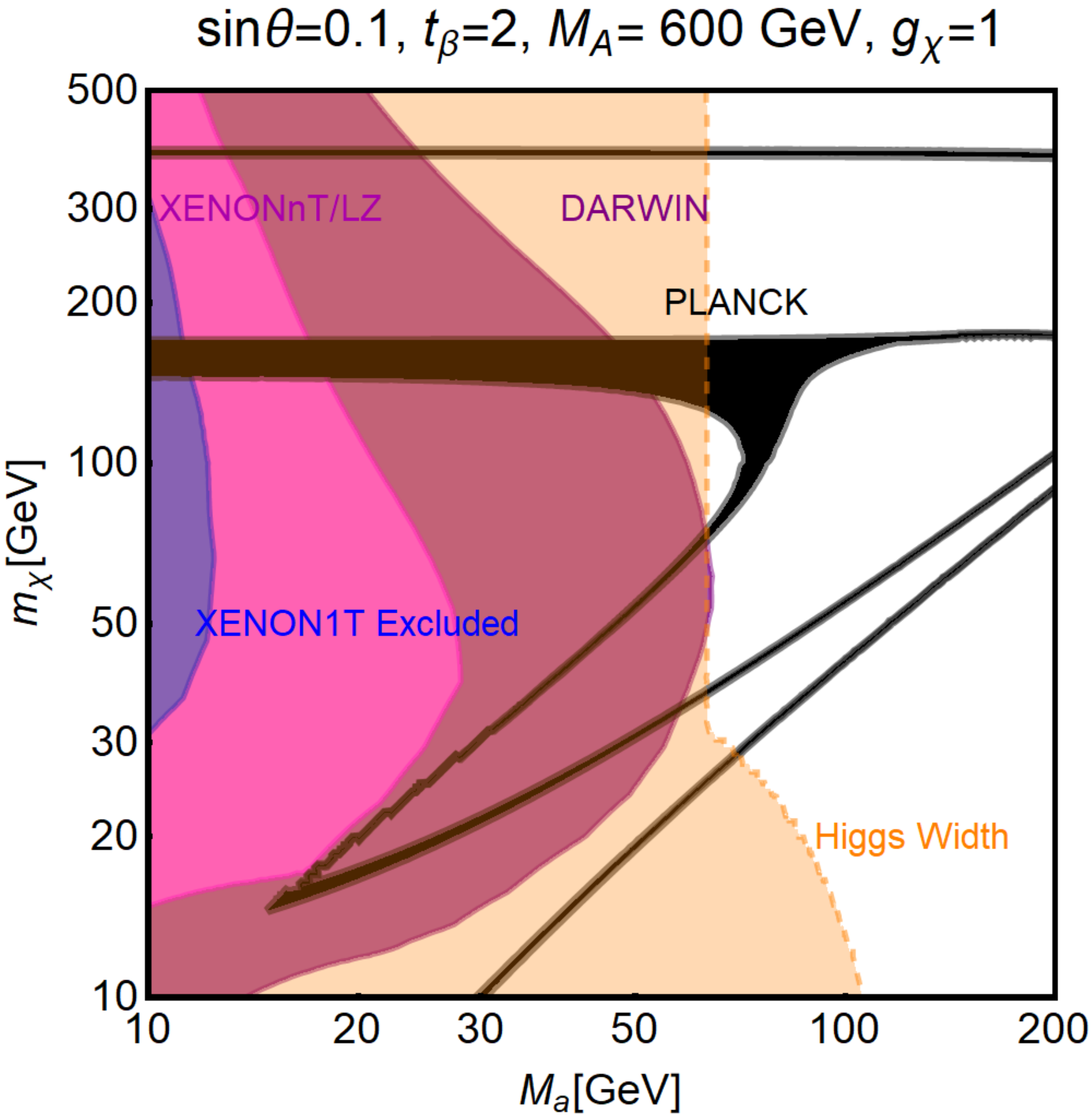}~
\includegraphics[width=5.2cm,height=7cm]{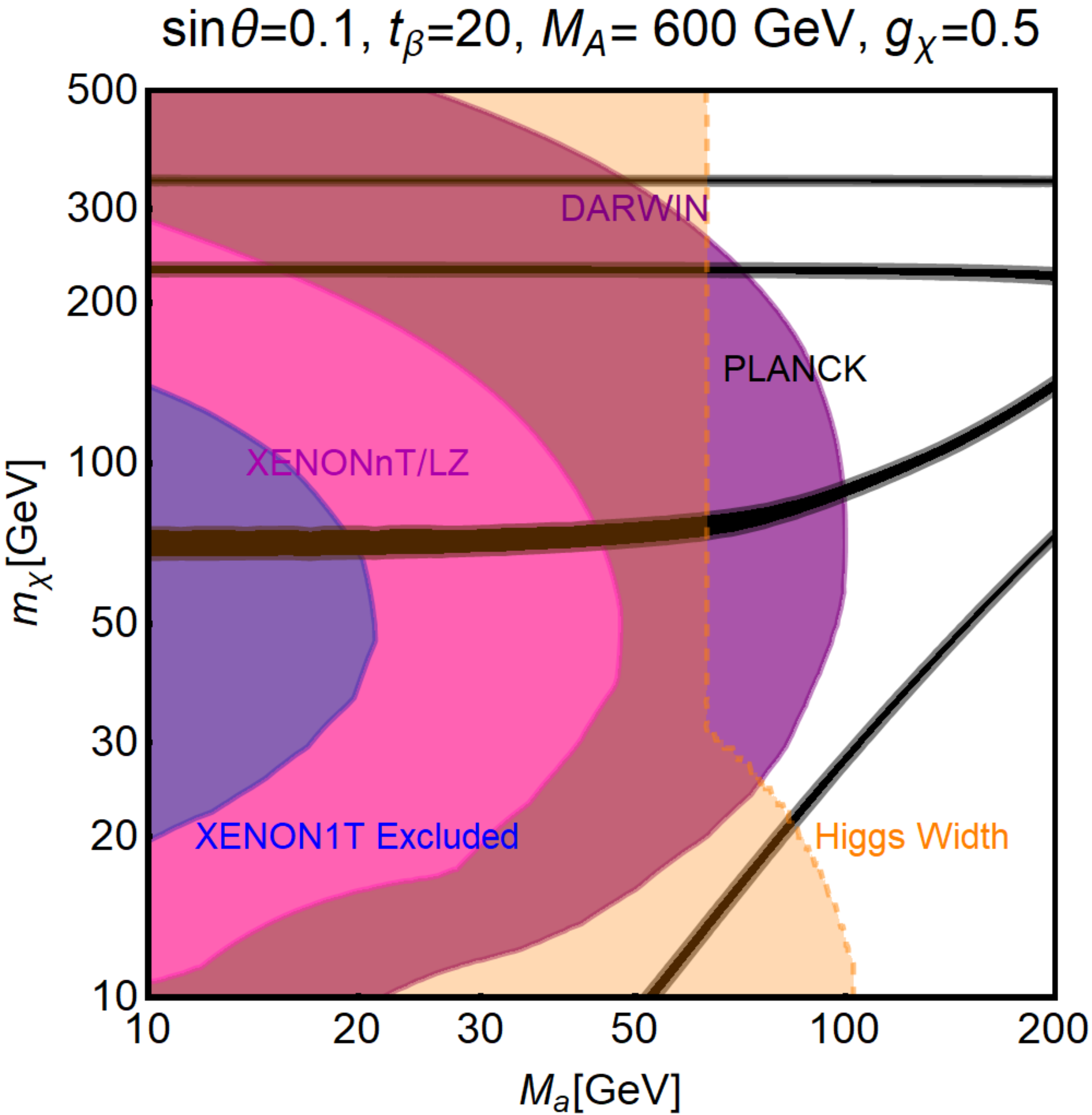}!
\includegraphics[width=5.2cm,height=7cm]{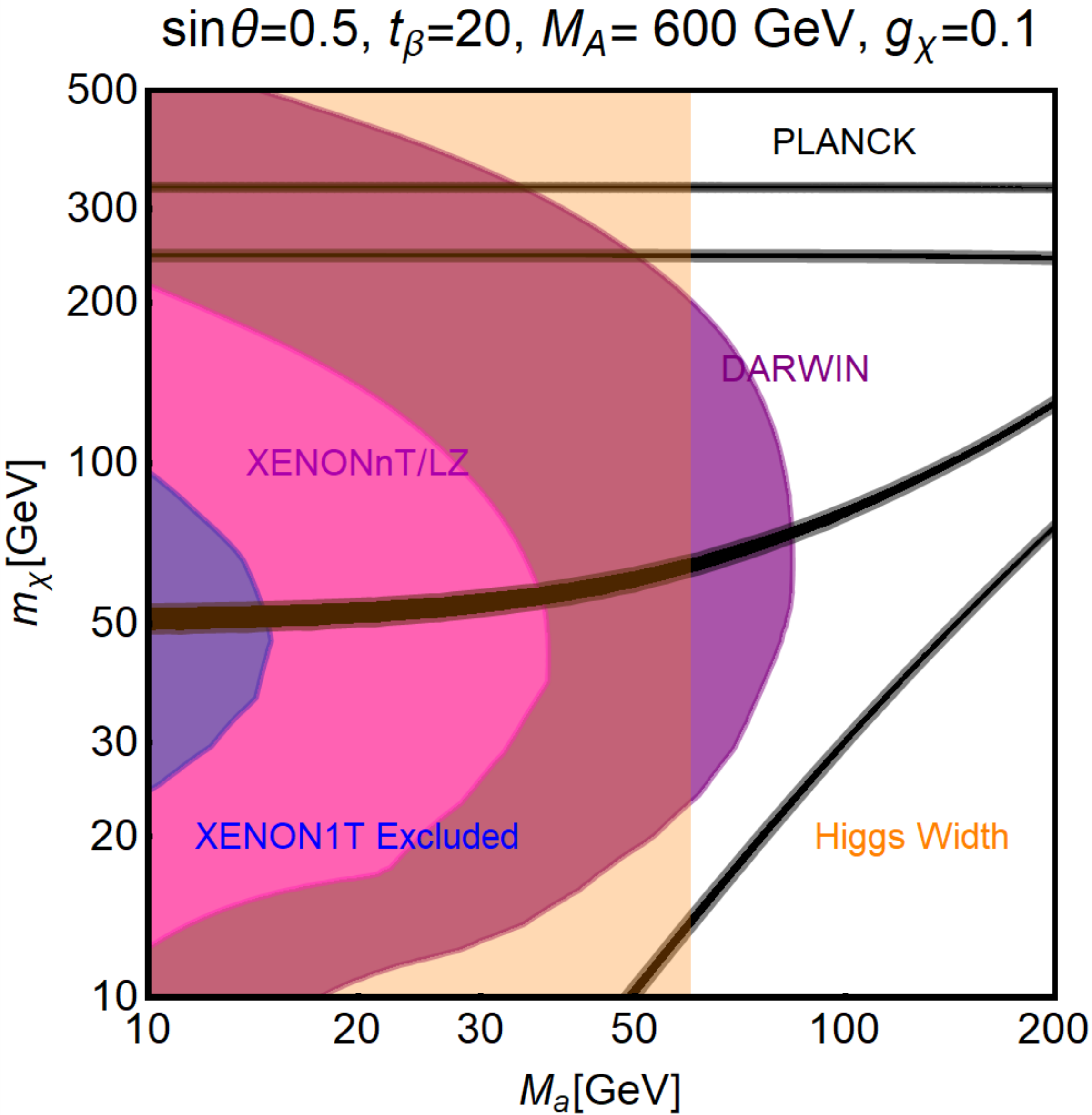}
}
\vspace*{-.01cm}
\caption{Summary of the constraints on the 2HD+a model in the plane $[m_\chi,M_a]$ for fixed values of $g_\chi$, $\theta$, $\tb$ and $M_A$; the correct relic density and the exclusion or future sensitivities of direct detection experiments and exclusion by invisible Higgs decays are shown~\cite{DMreview}.}
\label{fig:2HDa-DM}
\vspace*{-.3cm}
\end{figure}

\underline{Illustrations}. The complementarity of the LHC searches for the 2HD+S and 2HD+a models is illustrated in Fig.~\ref{fig:2HDMS-LHC}, which shows the regions of the plane formed by $M_A$ and the mass of the singlet--like mediator that are excluded at $2\sigma$ by the mono--$h$, mono--$Z$, $t\bar t$ resonance and invisible Higgs decay searches, for $\tb=1$: the mono--$Z$ searches are the most constraining ones for both models, excluding $M_A$ values up to about 1 TeV for light mediators, while the $t\bar t$ resonance searches exclude a band of heavy Higgs masses independently of the mediator mass~\cite{Arcadi:2020gge}. The astroparticle constraints on the 2HD+a model are further summarized in Fig.~\ref{fig:2HDa-DM} in the plane $[m_\chi,M_a]$ for fixed values of the other parameters: the correct relic density is obtained along the black contours, mostly near the $s$--channel pole $m_\chi\approx\frac12M_a$, while the regions excluded by XENON1T, those that will be probed by LZ, XENONnT and DARWIN, and those excluded by the invisible Higgs decays are also shown~\cite{DMreview}.

\subsection{Further extensions of the Higgs sector}
\label{sec:2.5}

Finally, in this section, we briefly discuss other extensions of the minimal Higgs sectors considered so far: the 2HDM with explicit CP violation in the scalar sector, which provides the new sources of CP violation needed for electroweak baryogenesis; the models with three Higgs doublets, which allow for CP violation in the Higgs sector together with natural flavor conservation and for richer DM scenarios; the models with Higgs triplets, which are motivated by the generation of neutrino masses.\vspace*{-3mm}~\cite{Ivanov:2017dad,Weinberg:1976hu,Georgi:1985nv,Chanowitz:1985ug,Gunion:1989ci} 

\subsubsection{The CP--violating 2HDM}
\label{sec:2.5.2}

The 2HDM was originally introduced precisely as a way to break CP spontaneously~\cite{Lee:1973iz}, and the Higgs sector of 2HDMs offers new sources of CP violation, either spontaneous or explicit~\cite{Weinberg:1976hu}. Such new sources are required to generate the baryon asymmetry of the universe through electroweak baryogenesis, as the CP violation of the CKM matrix is far too small; in addition, the second doublet allows for a strong first--order electroweak phase transition. The simplest version is the complex 2HDM (C2HDM), in which CP is explicitly violated in the scalar potential while the softly broken $Z_2$ symmetry is kept in the Yukawa sector to avoid flavor--changing neutral currents~\cite{Ginzburg:2002wt,Fontes:2017zfn}.

The C2HDM potential has the form of the 2HDM potential of eq.~(\ref{eq:scalar_potential}), but with complex parameters $m_{12}^2$ and $\lambda_5$; the other parameters are real by hermiticity. After electroweak symmetry breaking, a possible relative phase between the two vevs can be removed by a change of basis, and the minimization conditions relate the two sources of CP violation,
${\rm Im}(m_{12}^2)=v_1v_2\,{\rm Im}(\lambda_5)$, 
so that there is only one independent CP--violating phase~\cite{Muhlleitner:2017dkd}. The charged sector is the same as in the 2HDM, but the three neutral fields, the two CP--even components $\rho_1$, $\rho_2$ and the CP--odd component $\rho_3$ of the second doublet in the Higgs basis, now mix into three neutral states $H_{1,2,3}$ without definite CP quantum numbers,
\bea
(H_1,H_2,H_3)^T=R\,(\rho_1,\rho_2,\rho_3)^T\, ,
\label{eq:C2HDM-mix}
\eea
with the orthogonal matrix $R$ parameterized as in eq.~(\ref{eq:N2HDM-R}) by three angles $\alpha_{1,2,3}$, and the states ordered in mass. The model has 9  parameters, which can be chosen as~\cite{Muhlleitner:2017dkd}
\bea
v\, ,\ \tb\, ,\ \alpha_1\, ,\ \alpha_2\, ,\ \alpha_3\, ,\ M_{H_i}\, ,\ M_{H_j}\, ,\ M_{H^\pm}\, ,\ {\rm Re}(m_{12}^2)\, ,
\label{eq:C2HDM-par}
\eea
where $M_{H_i}$ and $M_{H_j}$ are two of the three neutral masses, the third one being a derived quantity. The CP--conserving 2HDM is recovered for $\alpha_2=\alpha_3=0$ and $\alpha_1=\alpha+\frac\pi2$.

The couplings of the neutral states to gauge bosons are, normalized to the SM ones, $g_{H_iVV}=c_\beta R_{i1}+s_\beta R_{i2}$, and satisfy the sum rule $\sum_ig^2_{H_iVV}=1$, as in the N2HDM; the CP--odd component $R_{i3}$ does not couple to gauge boson pairs at tree level. The Yukawa couplings of each state have both a CP--even (scalar) and a CP--odd (pseudoscalar) part,
\bea
{\cal L}_Y\supset- {m_f}/{v}\ \bar f\left(c^e_i+i\gamma_5c^o_i\right)f\,H_i\, ,
\label{eq:C2HDM-Yuk}
\eea
where, for instance in Type I and for all fermions, $c^e_i=R_{i2}/s_\beta$ and $c^o_i=-R_{i3}/t_\beta$ (with an opposite sign for down--type quarks and leptons), the other Yukawa types following the assignments of the 2HDM~\cite{Fontes:2017zfn}. For the SM--like Higgs state, the presence of both $c^e$ and $c^o$ is precisely the CP--violating Yukawa structure of eq.~(\ref{eq:CPHff}) in chapter~1, with $\kappa_f=c^e$ and $\tilde\kappa_f=c^o$. The pseudoscalar admixture of a state $H_i$ is $\Psi_i=R_{i3}^2$.

 The theoretical constraints are those of the 2HDM, boundedness from below, perturbative unitarity and global minimum. The experimental constraints are also similar, with the electroweak precision data constraining the mass splittings and the flavor data the charged Higgs mass, $M_{H^\pm}\gsim500$--600 GeV in Type II and flipped models. The new and most stringent constraint on the CP--violating phases comes from the electric dipole moments, in particular that of the electron, which is generated at two loops by Barr--Zee type diagrams involving the top quark, $W$ boson and charged Higgs loops~\cite{BarrZee,Inoue:2014nva}; the limits set by the ACME and JILA experiments~\cite{ACME:2018yjb,Roussy:2022cmp} exclude large parts of the parameter space, although cancellations among the different contributions can occur. The measurements of the couplings of the observed Higgs boson constrain its pseudoscalar admixture: with the data available in 2017, $\Psi\lsim10\%$ in Type II, and a measurement of $\mu_{VV}$ with a 5\% precision would reduce it below 7\%~\cite{Muhlleitner:2017dkd}. Today, the direct measurements of the CP properties of the Higgs couplings to $\tau$ leptons and top quarks discussed in chapter~1, which give CP--mixing angles compatible with zero with uncertainties of about $15^\circ$ for the $\tau$ lepton, provide direct constraints on the CP--odd Yukawa couplings of the SM--like state.

Coming to LHC phenomenology, the heavy neutral states of the C2HDM have both scalar and pseudoscalar couplings and can thus be produced in gluon fusion and decay into fermion pairs through both components, while their couplings to gauge bosons are reduced. The most interesting feature is that some decays which are forbidden in the CP--conserving case become possible. In particular, the simultaneous observation of the three decays
\beq
H_3\to ZH_2\, ,\qquad H_3\to ZH_1\, ,\qquad H_2\to ZH_1\, ,
\label{eq:C2HDM-ZH}
\eeq
or of combinations such as $H_i\to ZH_j$ together with $H_i\to ZZ$, would be an unambiguous signal of CP violation, since in a CP--conserving theory the $Z$ boson couples only to pairs of neutral states with opposite CP quantum numbers~\cite{Fontes:2015xva}. Other probes are the angular correlations in the decays of the heavy states into $\tau$ pairs and in their associated production with top quarks, which measure the CP--odd components of their Yukawa couplings, as was done for the 125 GeV Higgs boson. Finally, as the C2HDM provides both new sources of CP violation and a strong first--order phase transition for sizable mass splittings among the heavy states, it is a minimal framework for electroweak baryogenesis; the corresponding parameter space is however strongly constrained by the electron EDM.

\begin{figure}[!h]
\centering
\begin{minipage}[c]{0.68\textwidth}\centering\includegraphics[width=\textwidth]{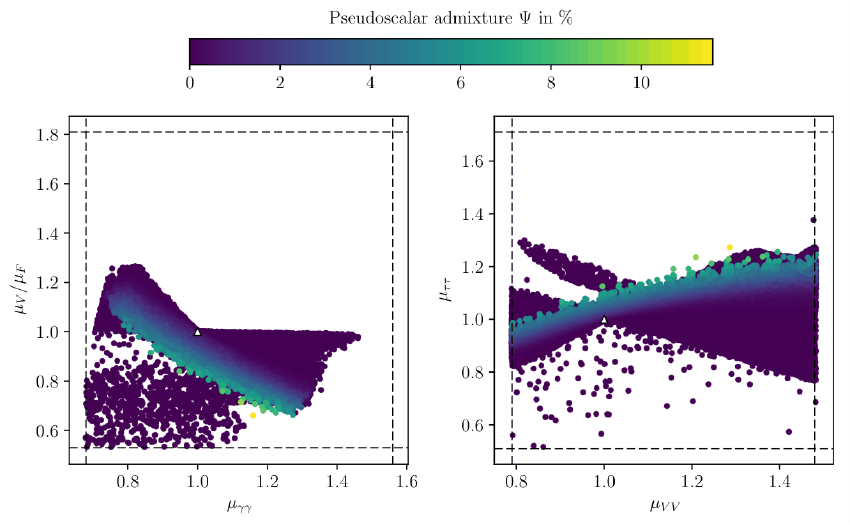}\end{minipage}
\caption{Pseudoscalar admixture $\Psi$ of the 125 GeV Higgs boson (color code) in the Type II C2HDM as a function of the most constraining signal strengths; the dashed lines show the experimental limits and the white triangle the SM value~\cite{Muhlleitner:2017dkd}.}
\label{fig:C2HDM-Psi}
\end{figure}

The constraint on the CP--odd admixture of the observed Higgs boson from the measurements of its couplings is illustrated in Fig.~\ref{fig:C2HDM-Psi} for the Type II C2HDM, where the pseudoscalar admixture $\Psi$ of the 125 GeV state, given by the color code, is shown as a function of the most constraining signal strengths, the dashed lines indicating the experimental limits at the time and the white triangle the SM value~\cite{Muhlleitner:2017dkd}.

\begin{figure}[!h]
\centering
\includegraphics[width=0.68\textwidth]{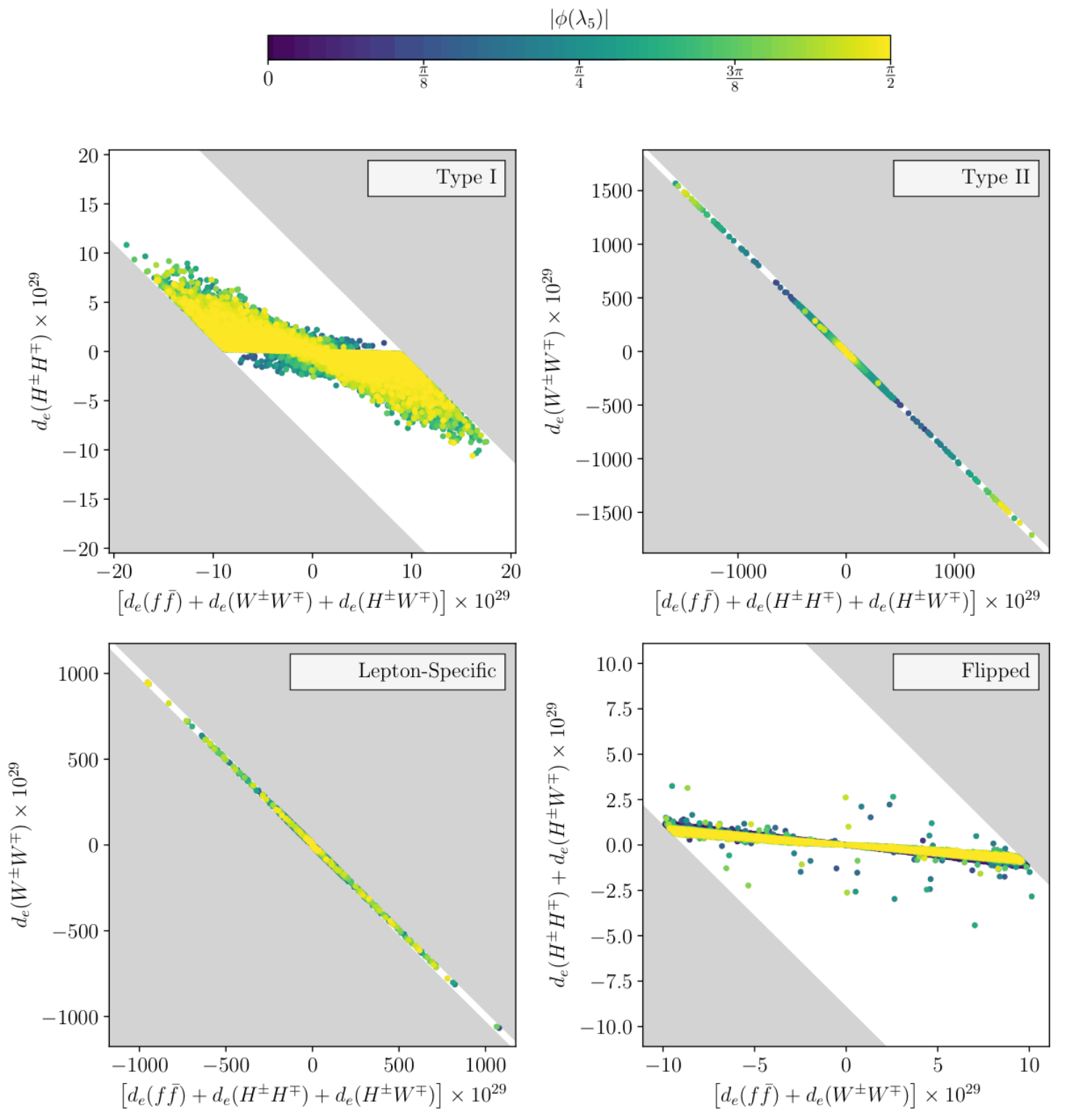}
\caption{Contributions to the electron EDM from different classes of two--loop diagrams, plotted against each other, for the C2HDM points that pass all other constraints in Type I (top left), Type II (top right), lepton--specific (bottom left) and flipped (bottom right) models; the color code gives the CP--violating phase $|\phi(\lambda_5)|$, the gray regions are excluded by the EDM constraints alone, and the colored points pass all the constraints~\cite{Fontes:2017zfn}.}
\label{fig:C2HDM-EDM}
\end{figure}

Finally, for the EDM constraints, the importance of the cancellations between the various contributions to the electron EDM is illustrated in Fig.~\ref{fig:C2HDM-EDM}, which shows, in the four Yukawa types, the contributions of the different classes of two--loop diagrams to the electron EDM (with $W$ boson loops, fermion loops, charged Higgs loops and charged Higgs plus $W$ loops), grouped according to their relative sign and plotted against each other~\cite{Fontes:2017zfn}: the points that pass all the constraints, the EDM limit included, lie along bands in which the contributions have opposite signs and cancel to a large extent, in particular in Type II. This allows for CP--violating phases that are much larger than naively expected, at the price of correlations among the parameters, and makes the direct observation of CP violation in the Higgs sector at the LHC possible.

\clearpage
\subsubsection{The general (flavor) 2HDM}
\label{sec:g2HDM}

 In the 2HDMs discussed so far, a discrete $Z_2$ symmetry ensures that each type of fermion couples to only one Higgs doublet, so that the Higgs couplings are flavor diagonal at tree level~\cite{Glashow:1976nt}. Without such a symmetry, both doublets couple to all fermions and, as the two Yukawa matrices cannot be diagonalized simultaneously, tree-level  flavor--changing neutral Higgs (FCNH) couplings appear at tree level. It was argued long ago that these couplings could be acceptable if they scale like $\sqrt{m_f}$~\cite{Cheng:1987rs}, which makes the couplings involving top quarks the largest ones, and the phenomenology of this ``Type III'' 2HDM was studied in Ref.~\cite{Atwood:1996vj}. The general 2HDM, or g2HDM, has been revived after the Higgs discovery by Hou and collaborators~\cite{Chen:2013qta,Hou:2017hiw,Hou:2020chc,Crivellin:2013wna,Crivellin:2015mga,Crivellin:2015hha}, who pointed out that the approximate alignment of the observed Higgs provides a natural suppression of its FCNH couplings, without any symmetry, while the heavy Higgs bosons can have extra Yukawa couplings of order one, which offer a rich phenomenology and could drive electroweak baryogenesis.

\begin{figure}[!h]
\centering
\vspace*{-.1cm}
\begin{minipage}[c]{0.5\textwidth}\centering\includegraphics[width=\textwidth]{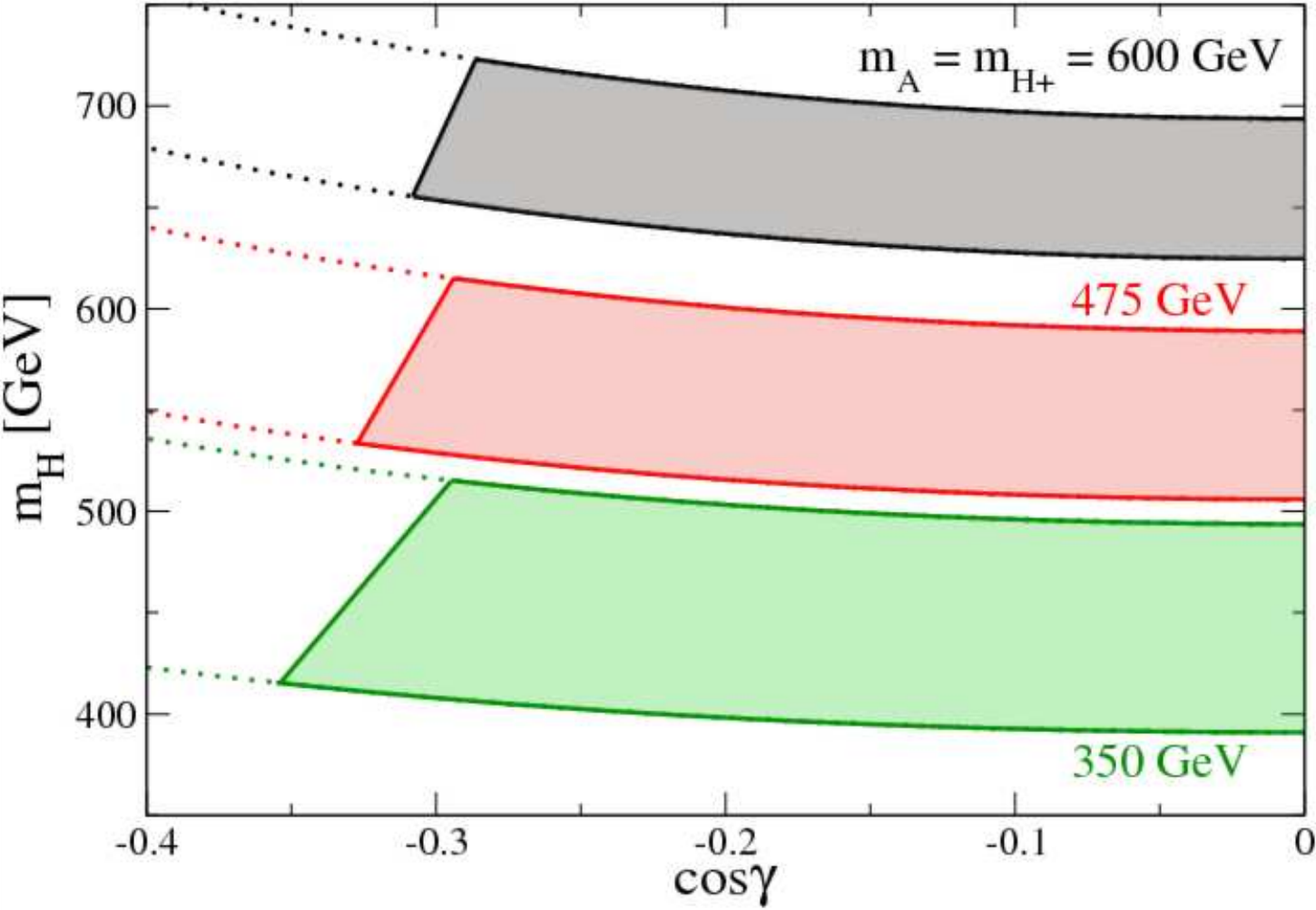}\end{minipage}\hspace*{.2cm}
\begin{minipage}[c]{0.48\textwidth}\centering\includegraphics[width=\textwidth]{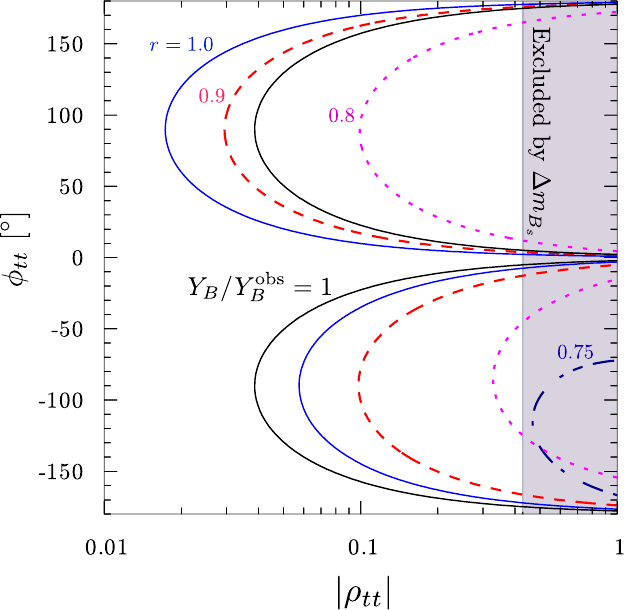}\end{minipage}
\vspace*{-.2cm}
\caption{Left: the CP--even $H$ mass versus the alignment parameter $c_\gamma=\cos\gamma$ for different $M_A\!=\!M_{H^\pm}$ values and ${\cal O}(1)$ quartic couplings in the g2HDM~\cite{Hou:2017hiw}. Right: regions of the $[|\rho_{tt}|,\phi_{tt}]$ plane allowed at $2\sigma$ by the electron EDM measurement for some $r$ values; the observed baryon asymmetry is obtained to the right of the black solid contour and the gray region is excluded by $B_s$ mixing, for $c_\gamma\!=\!0.1$ and $M_H\!=\!M_A\!=\!M_{H^\pm}\!=\!\frac12\,$TeV~\cite{Fuyuto:2019svr}.}
\label{fig:g2HDM-theory}
\vspace*{-.5cm}
\end{figure}

In the Higgs basis, in which only one doublet acquires a vev, the Yukawa interactions of the neutral and charged Higgs bosons read~\cite{Hou:2017hiw,Fuyuto:2017ewj}
\bea
{\cal L}_Y &=& -\frac{1}{\sqrt2}\sum_{f=u,d,\ell}\bar f_i\Big[\big(-\lambda^f_i\delta_{ij}s_\gamma+\rho^f_{ij}c_\gamma\big)h+\big(\lambda^f_i\delta_{ij}c_\gamma+\rho^f_{ij}s_\gamma\big)H-i\,{\rm sgn}(Q_f)\,\rho^f_{ij}A\Big]P_R f_j \nonumber \\
&& -\,\bar u_i\big[(V\rho^d)_{ij}P_R-(\rho^{u\dagger}V)_{ij}P_L\big]d_j H^+ - \bar\nu_i\,\rho^\ell_{ij}P_R\,\ell_j\,H^+ + {\rm h.c.}\,,
\label{eq:g2HDM-Y}
\eea
where $\lambda^f_i=\sqrt2m_i^f/v$ are the SM Yukawa couplings, $V$ is the CKM matrix, $\rho^f$ are the extra Yukawa matrices, which are in general complex and non--diagonal, and $c_\gamma\equiv\cos\gamma$, with $\gamma$ the mixing angle between the two CP--even states, corresponds to $\cos(\beta-\alpha)$ in the usual 2HDMs. The observed Higgs boson $h$ couples to the extra Yukawa couplings only through $c_\gamma$, so that its FCNH couplings, such as $h\bar tc$, vanish in the alignment limit $c_\gamma\to0$, while the heavy states $H$, $A$ and $H^\pm$ couple to them without suppression. As there is no $\tan\beta$ in the Higgs basis, the Higgs potential is described by the quartic couplings $\eta_i$, and it was shown that approximate alignment emerges naturally when these couplings are of order one and the heavy Higgs bosons have masses of a few hundred GeV~\cite{Hou:2017hiw}. This is illustrated in the left panel of Fig.~\ref{fig:g2HDM-theory}: for $M_A=M_{H^\pm}$ between 350 and 600 GeV and quartic couplings of order one, $|c_\gamma|$ is below about 0.3 and decreases when the heavy states become heavier, close to the constraints from the measured Higgs couplings.

 The extra top Yukawa coupling $\rho_{tt}$, if it is complex and of order $10^{-1}$--1, provides a new source of CP violation that can generate the baryon asymmetry of the universe during a first--order electroweak phase transition, which is possible for $O(1)$ quartic couplings and sub--TeV heavy Higgs bosons~\cite{Fuyuto:2017ewj}. The main constraint on this scenario is the bound on the electron EDM from the ACME experiment, as ${\rm Im}\,\rho_{tt}$ contributes to it through two--loop Barr--Zee diagrams. It was shown that this constraint can be evaded through a cancellation between the $\rho_{tt}$ and $\rho_{ee}$ contributions, which occurs naturally if the extra Yukawa couplings follow the mass and mixing hierarchy of the SM ones, $\rho_{ff}/\rho_{tt}\simeq r\,\lambda_f/\lambda_t$ with $r$ of order one~\cite{Fuyuto:2019svr}. This is shown in Fig.~\ref{fig:g2HDM-theory} (right) in the plane $[|\rho_{tt}|,\phi_{tt}]$ for $c_\gamma=0.1$ and $M_H\!=\!M_A\!=\!M_{H^\pm}\!=\!500$ GeV: the regions allowed by the EDM measurement, for several values of the ratio $r$, overlap with the region to the right of the black contour, in which the observed baryon asymmetry can be generated, while the region of large $|\rho_{tt}|$ is excluded by $B_s$--$\bar B_s$ mixing. The flavor constraints, in particular from $B_q$ mixing and $b\to s\gamma$, constrain the couplings $\rho_{tt}$ and $\rho_{tc}$ to be below about 1 for heavy Higgs masses of a few hundred GeV~\cite{Altunkaynak:2015twa,Hou:2020chc}.

\begin{figure}[!h]
\vspace*{-.5cm}
\centering
\begin{minipage}[c]{0.5\textwidth}\centering\includegraphics[width=\textwidth]{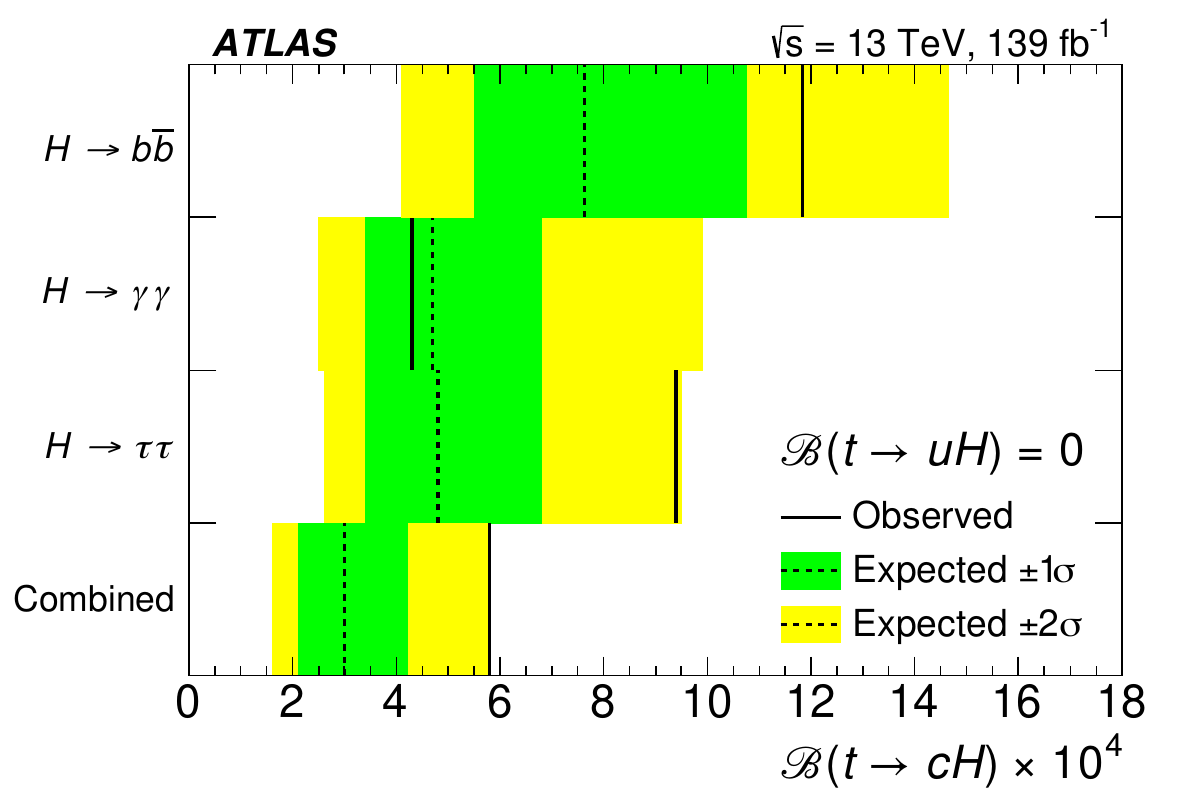}\end{minipage}\hfill
\begin{minipage}[c]{0.48\textwidth}\centering\includegraphics[width=\textwidth]{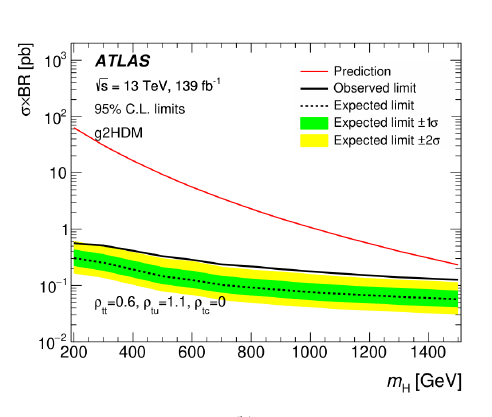}\end{minipage}
\vspace*{-.5cm}
\caption{Left: 95\%CL upper limits on ${\rm BR}(t\to ch)$ from the ATLAS searches with $h\to b\bar b$, $\gamma\gamma$ and $\tau\tau$ and their combination, assuming ${\rm BR}(t\to uh)=0$~\cite{ATLAS:2023tcH}. Right: observed and expected 95\%CL upper limits on the cross section times branching ratio for a heavy Higgs boson of the g2HDM produced with top quarks and decaying into $t\bar t$ or $t\bar q$, as a function of its mass, from the ATLAS search in multilepton final states with 139 fb$^{-1}$, compared with the prediction for $\rho_{tt}=0.6$, $\rho_{tu}=1.1$ and $\rho_{tc}=0$ (red line)~\cite{ATLAS:2024itc}. }
\label{fig:g2HDM-LHC}
\vspace*{-.2cm}
\end{figure}

As for the LHC phenomenology and searches, the g2HDM leads to distinctive signatures at the LHC. First, the observed Higgs boson can have the FCNH coupling $h\bar tc$, proportional to $\rho_{tc}c_\gamma$, which induces the decay $t\to ch$. ATLAS has searched for this decay, and for the corresponding production $pp\to th$, in the $h\to\gamma\gamma$, $\tau\tau$ and $b\bar b$ channels with the full Run~II data; the combination sets the upper limit ${\rm BR}(t\to ch)<5.8\times10^{-4}$ at 95\%CL, the limit on ${\rm BR}(t\to uh)$ being of similar size~\cite{ATLAS:2023tcH}, as shown in the left panel of Fig.~\ref{fig:g2HDM-LHC}; for $\rho_{tc}$ of order one, this constrains $c_\gamma$ to be small, in agreement with approximate alignment. 

Second, the heavy Higgs bosons can be produced in association with top quarks through the couplings $\rho_{tc}$ and $\rho_{tu}$, in particular in the process $cg\to tH/tA$, followed by the decays $H/A\to t\bar t$ or $t\bar c$, leading to final states with same--sign top quark pairs, three top quarks or four top quarks~\cite{Kohda:2017fkn,Hou:2020chc}, while the charged Higgs can be produced in $cg\to bH^+$ through the coupling $\rho_{tc}$. ATLAS has performed a search for these signatures in multilepton final states with 139 fb$^{-1}$, using 17 signal regions with two same--sign leptons or three leptons~\cite{ATLAS:2024itc}. 

A mild excess was observed, which is best fitted with the couplings $\rho_{tt}=0.6$, $\rho_{tu}=1.1$ and $\rho_{tc}=0$; however, as shown in Fig.~\ref{fig:g2HDM-LHC} (right), the predicted cross section for these couplings is above the observed limit, so that a heavy Higgs boson with these couplings is excluded for masses between 200 and 1500 GeV. More generally, these searches, together with the four--top quark measurements, probe the couplings $\rho_{tt}$, $\rho_{tc}$ and $\rho_{tu}$ down to values of a few tenths for masses of a few hundred GeV, and the HL--LHC could probe a large part of the parameter space in which the g2HDM could generate the baryon asymmetry~\cite{Hou:2020chc}.

The extra Yukawa couplings need not be arbitrary, as they can be dictated by a flavor symmetry. In the two--Higgs doublet flavor models of Refs.~\cite{Bauer:2015fxa,Bauer:2015kzy}, an Abelian flavor symmetry \`a la Froggatt--Nielsen~\cite{Froggatt:1978nt}, broken at the electroweak scale, allows only the top quark to have a renormalizable Yukawa coupling, the other ones being generated by higher--dimensional operators involving the two Higgs doublets, as in earlier proposals in which the flavon was identified with the Higgs field~\cite{Babu:1999me,Giudice:2008uua}. The hierarchies of the fermion masses and mixing angles then follow from powers of a small parameter tied to the electroweak scale, and the couplings of the $h$ boson to the light fermions deviate from the SM ones in a correlated way. Combined with the flavor, electroweak precision and Higgs data, these constructions predict additional Higgs bosons with masses below about 700 GeV, within the reach of the LHC~\cite{Bauer:2015kzy}.\vspace*{-2mm}

\subsubsection{The three--Higgs doublet model}
\label{sec:3HDM}

Models with three Higgs doublets (3HDMs) are the next step in the extension of the Higgs sector by doublets, which all preserve $\rho=1$ at tree level. They have a long history: it was in a 3HDM that Weinberg first showed that CP violation can arise in the Higgs sector while natural flavor conservation is preserved, which is not possible in the 2HDM~\cite{Weinberg:1976hu}. The number of doublets can also be related to the number of fermion generations, and 3HDMs are natural frameworks for flavor symmetries acting on the scalar and fermion sectors, which can explain some features of the fermion masses and mixing. In addition, inert 3HDMs, in which one or two doublets are odd under a discrete symmetry, provide richer DM scenarios than the inert doublet model of the 2HDM. The general 3HDM potential contains a very large number of parameters, and most studies impose symmetries that reduce it; the classification of the symmetries that can be imposed on the scalar potential of 3HDMs has been the subject of extensive studies~\cite{Ferreira:2008zy,Ivanov:2017dad,Keus:2013hya}.

 With three doublets $\Phi_{1,2,3}$, each of hypercharge $Y=1$, the scalar potential contains quadratic terms $m_{ij}^2\Phi_i^\dagger\Phi_j$ and quartic terms $\lambda_{ijkl}(\Phi_i^\dagger\Phi_j)(\Phi_k^\dagger\Phi_l)$, with 9 quadratic and 45 quartic real parameters in the most general case. Imposing a symmetry drastically reduces this number. For instance, with a $Z_2\times Z_2$ or a $Z_3$ symmetry, under which the doublets transform with different charges, the potential takes the form
\beq
V\!=\!\Sigma_i m_{ii}^2 \Phi_i^\dagger\Phi_i\!+\!\Sigma_i\frac{\lambda_i}{2}(\Phi_i^\dagger\Phi_i)^2\!+\!
\Sigma_{i<j}\left[\lambda_{ij}(\Phi_i^\dagger\Phi_i)(\Phi_j^\dagger\Phi_j)\!+\!\lambda'_{ij}(\Phi_i^\dagger\Phi_j)(\Phi_j^\dagger\Phi_i)\right] 
\!+\! V_{\rm sym}(\Phi_{1,2,3})+{\rm h.c.}\, , ~~~~ 
\label{eq:3HDM-V}
\eeq
where $i,j\!=\!${\small 1,2,3} and $V_{\rm sym}$ contains the few phase--dependent terms allowed by the symmetry, such as $(\Phi_i^\dagger\Phi_j)^2$ for $Z_2\times Z_2$ or $(\Phi_1^\dagger\Phi_2)(\Phi_1^\dagger\Phi_3)$--type terms for $Z_3$, and the symmetry can be softly broken by quadratic terms $m_{ij}^2\Phi_i^\dagger\Phi_j$, $i\neq j$. When the three doublets acquire vevs $v_{1,2,3}$, with $v_1^2+v_2^2+v_3^2=v^2$, the spectrum consists of three CP--even states $H_{1,2,3}$, one of which is identified with the observed Higgs boson, two CP--odd states $A_{1,2}$ and two pairs of charged Higgs bosons $H_{1,2}^\pm$; with complex parameters, the neutral states mix and do not have definite CP quantum numbers. The vevs are parameterized by two angles, $\tan\beta_1=v_2/v_1$ and $\tan\beta_2=\sqrt{v_1^2+v_2^2}/v_3$, and the neutral and charged sectors by several mixing angles; as in the 2HDM, there is an alignment limit in which one of the CP--even states has exactly the couplings of the SM Higgs boson~\cite{Ivanov:2017dad,Boto:2021qgu}.

To avoid FCNCs at tree level, natural flavor conservation can be imposed through the symmetry, each type of fermions coupling to a single doublet. In addition to the analogs of the four 2HDM types, a new possibility arises, called Type Z or the ``democratic'' 3HDM, in which the up--type quarks, the down--type quarks and the charged leptons couple to three different doublets~\cite{Cree:2011uy,Boto:2021qgu}. The couplings of the charged Higgs bosons to the three types of fermions are then controlled by independent combinations of the mixing angles, which can lead to cancellations in the contributions to flavor observables. In particular, the bound $M_{H^\pm}\gsim500$--600 GeV from $B\to X_s\gamma$ in the Type II 2HDM can be evaded, and light charged Higgs bosons, even below the top quark mass, are allowed in some 3HDMs~\cite{Akeroyd:2016ssd}. The current constraints on the Type Z model with a $Z_3$ symmetry, including unitarity, boundedness from below, electroweak precision observables, flavor physics and the LHC Higgs data, have been studied in detail in Refs.~\cite{Boto:2021qgu,Boto:2023fpg}, which have shown that the model can be distinguished from the 2HDM through the pattern of the couplings of the observed Higgs boson to the different fermions and through the properties of the additional states.

The phenomenology of 3HDMs generalizes that of the 2HDM with two sets of heavy states. A striking possibility is that of light charged Higgs bosons, produced in top quark decays, $t\to H^+b$, and decaying with a large branching ratio into quarks, $H^+\to c\bar b$ or $c\bar s$, rather than into $\tau\nu$ as in the 2HDM, a pattern that is possible because the couplings to quarks and leptons are independent~\cite{Akeroyd:2016ssd,Akeroyd:2018axd}. The searches for $t\to H^+b$ with $H^+\to c\bar b$ performed with the full Run~II data are thus particularly relevant for 3HDMs; interestingly, ATLAS observed a mild excess, with a local significance of about $3\sigma$, for a charged Higgs mass of about 130 GeV~\cite{ATLAS:2023bzb}. The two pairs of charged Higgs bosons and the additional neutral states also lead to cascade decays among the scalars, $A_i\to H_j^\pm W^\mp$, $H_j^\pm\to H_iW^\pm$ and $A_i\to H_jZ$, with rates that can be larger than in the 2HDM.

 In inert 3HDMs, one or two doublets do not acquire a vev and are odd under an exact $Z_2$ symmetry, the lightest neutral inert state being the DM candidate. The case with one active doublet, which plays the role of the SM Higgs doublet, and two inert doublets, often denoted I(2+1)HDM, has been studied in detail by Keus, Moretti and collaborators~\cite{Keus:2014jha,Cordero-Cid:2016krd}. Compared to the inert doublet model, the presence of two inert doublets allows for new coannihilation channels and for a richer mass spectrum, which reopens parts of the parameter space that are excluded in the IDM, in particular in the intermediate mass region between about 80 and 500 GeV~\cite{Keus:2014jha}. Moreover, the inert sector can contain new sources of CP violation which, since they are confined to the dark sector, are not constrained by the EDMs at the same level as in the C2HDM, and which can affect the DM annihilation and possibly contribute to baryogenesis~\cite{Cordero-Cid:2016krd}. The case with two active doublets and one inert doublet combines the features of the 2HDM and of the inert doublet model. At the LHC, the inert states can be produced in pairs through gauge interactions, leading to final states with leptons and missing transverse energy, as in the IDM, and they can affect the loop--induced decays $h\to\gamma\gamma$ and $h\to Z\gamma$ through the charged inert states.

\begin{figure}[!h]
\begin{center}
\vspace*{.2cm}
\begin{tabular}{ll}
\hspace*{-1cm}
\begin{minipage}{8cm}
\vspace*{-3.9cm}
\includegraphics[width=8.5cm]{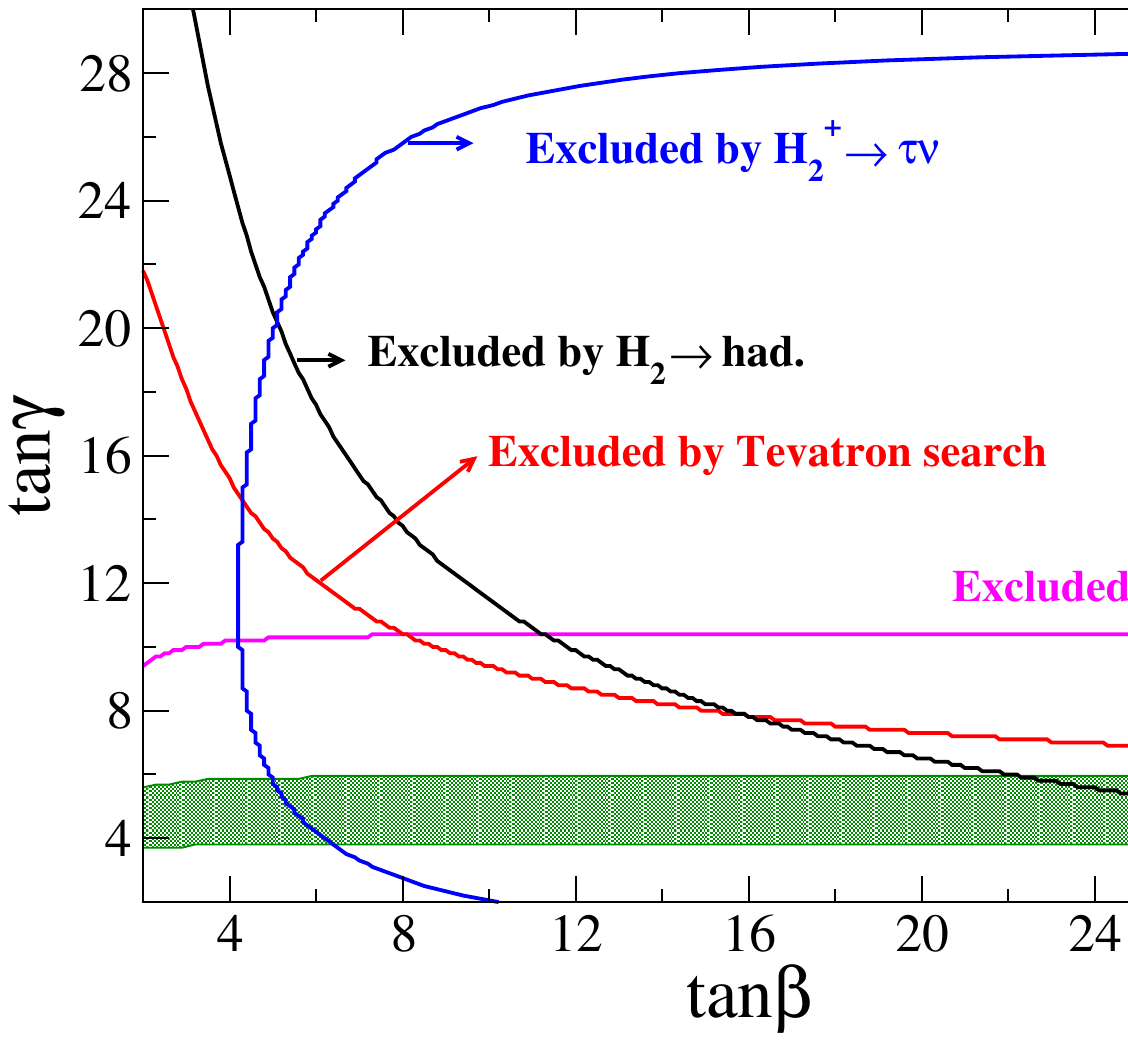}
\end{minipage}
& \hspace*{.6cm}
\begin{minipage}{8cm}
\includegraphics[width=8.5cm]{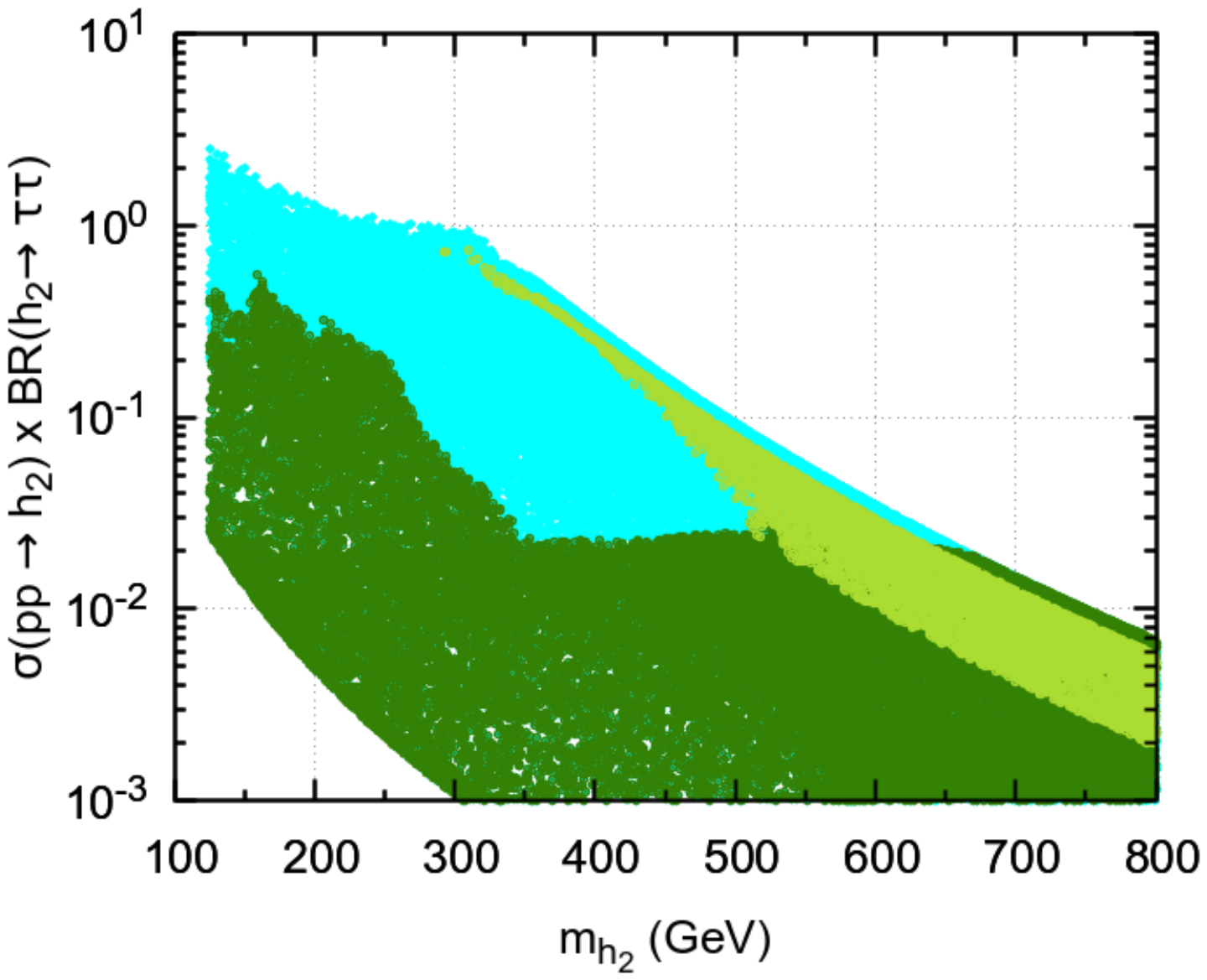}
\end{minipage}
\end{tabular}
\end{center}
\vspace*{-1cm}
\caption{Left: region of the $[\tan\beta,\tan\gamma]$ plane allowed by all constraints in the Type Z 3HDM with $M_{H_1^\pm}=83$ GeV and $M_{H_2^\pm}=160$ GeV (green hatched), with the regions excluded by the various searches~\cite{Akeroyd:2016ssd}. Right: $\sigma(pp\to H_2)\times{\rm BR}(H_2\to\tau\tau)$ as a function of $M_{H_2}$ in the Type Z 3HDM for points passing all constraints~\cite{Boto:2021qgu}.}
\label{fig:3HDM}
\vspace*{-2mm}
\end{figure}

\begin{figure}[!h]
\centering
\includegraphics[width=0.85\textwidth]{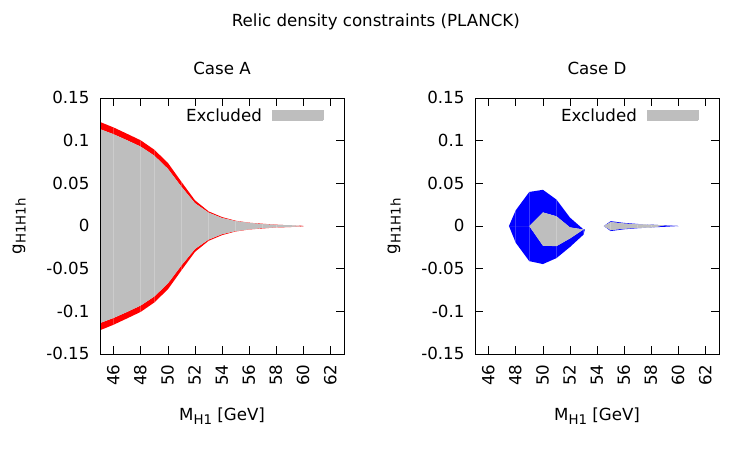}
\vspace*{-3mm}
\caption{Relic density constraints in the plane formed by the DM mass and its coupling to the Higgs boson in the inert I(2+1)HDM for two scenarios with different mass splittings among the inert states (cases A and D); the white and gray regions correspond to too little and too much relic abundance~\cite{Keus:2014jha}.}
\label{fig:I2HDM}
\vspace*{-3mm}
\end{figure}

 The phenomenology of the 3HDM is illustrated in Figs.~\ref{fig:3HDM} and \ref{fig:I2HDM}. In the Type Z model with a light charged Higgs boson, the region of the $[\tan\beta,\tan\gamma]$ plane allowed by all the constraints, including the LEP and Tevatron searches and the LHC searches for $H_1^\pm\to\tau\nu$ and $H_1^\pm\to c\bar s,c\bar b$, is shown in the left panel of Fig.~\ref{fig:3HDM} for $M_{H_1^\pm}=83$ GeV and $M_{H_2^\pm}=160$ GeV: a region with small $\tan\gamma$ values remains, in which ${\rm BR}(H_1^\pm\to c\bar b)$ is large~\cite{Akeroyd:2016ssd}. The right panel shows the rates $\sigma(pp\to H_2)\times{\rm BR}(H_2\to\tau\tau)$ for the second neutral CP--even state in the Type Z model as a function of its mass, for the points passing all constraints, illustrating that the heavier neutral states can be searched for in the standard channels~\cite{Boto:2021qgu}. In the inert I(2+1)HDM, the relic density constraint in the plane formed by the DM mass and its coupling to the Higgs boson is shown in Fig.~\ref{fig:I2HDM} for two of the scenarios of Ref.~\cite{Keus:2014jha}, with different mass splittings among the inert states: the correct relic density is obtained along narrow bands, which become very narrow close to the Higgs resonance, $m_{\rm DM}\approx\frac12M_h$, where the coupling must be very small.

\subsubsection{Models with Higgs triplets}
\label{sec:2.5.1}

 Extended Higgs sectors with isospin triplets naturally arise in several extensions of the SM, in particular in left--right symmetric models and in the type II seesaw mechanism for neutrino masses, in which a complex triplet $\Delta$ with hypercharge $Y=2$ couples to the lepton doublets and generates Majorana masses for the left--handed neutrinos~\cite{TypeIIseesaw,TypeIIseesaw_2,TypeIIseesaw_3,TypeIIseesaw_4,TypeIIseesaw_5}. The main experimental constraint on such models is the $\rho$ parameter which, contrary to the case of singlets and doublets, is not equal to one at tree level when a triplet acquires a vev. The minimal triplet model, often called the Higgs triplet model (HTM), contains the SM doublet $\Phi$ and the complex triplet $\Delta$, with vevs $v_d$ and $v_t$, respectively, with $v_d^2+2v_t^2\approx(246~{\rm GeV})^2$; the $\rho$ parameter is then given by
\bea
\rho=\frac{v_d^2+2v_t^2}{v_d^2+4v_t^2}\, ,
\label{eq:rho-triplet}
\eea
and the electroweak precision data require $v_t$ to be small, below a few GeV~\cite{Arhrib:2011uy}. 

Alternatively, the Georgi--Machacek model~\cite{Georgi:1985nv,Chanowitz:1985ug} contains a complex triplet with $Y=2$ and a real triplet with $Y=0$, arranged so that the potential is invariant under a global SU(2)$_L\times$SU(2)$_R$ symmetry broken to the custodial SU(2); $\rho=1$ is then preserved at tree level and the triplet vevs can be large. Two features of this model are worth noting. First, contrary to the case of singlets and doublets, the mixing with the custodial singlet of the triplets can make the couplings of the SM--like $h$ boson to $W$ and $Z$ bosons larger than in the SM, $\kappa_V>1$~\cite{Logan:2010en,Falkowski:2012vh}, so that the measurement of $\kappa_V$ in \S\ref{sec:1.4.1} directly constrains the triplet vev. Second, the custodial fiveplet couples to the $W$ and $Z$ bosons with a relative coupling $\kappa_W/\kappa_Z=-1/2$ instead of one: the possibility that the observed Higgs boson is the neutral member of this fiveplet, which would reduce the ratio of the $WW$ and $ZZ$ signal strengths by a factor of four, is thus excluded by the measured ratio $\lambda_{WZ}\approx1$~\cite{Low:2010jp,Low:2012rj}. Note, however, that the custodial symmetry is broken by the hypercharge interactions, so that some fine--tuning is required to keep $\rho$ close to one at the loop level~\cite{Gunion:1990dt}.

In the HTM, the most general renormalizable and gauge invariant scalar potential reads~\cite{Arhrib:2011uy}
\bea
V(\Phi,\Delta)&=&-M_\Phi^2\,\Phi^\dagger\Phi+\frac\lambda4(\Phi^\dagger\Phi)^2+M_\Delta^2\,{\rm Tr}(\Delta^\dagger\Delta)+\left[\mu\,\Phi^Ti\sigma_2\Delta^\dagger\Phi+{\rm h.c.}\right]  \\
&&+\lambda_1(\Phi^\dagger\Phi){\rm Tr}(\Delta^\dagger\Delta)+\lambda_2\left[{\rm Tr}(\Delta^\dagger\Delta)\right]^2+\lambda_3{\rm Tr}\left[(\Delta^\dagger\Delta)^2\right]+\lambda_4\,\Phi^\dagger\Delta\Delta^\dagger\Phi\, , \nonumber
\label{eq:HTM-V}
\eea
which depends on five dimensionless couplings $\lambda,\lambda_{1\cdots4}$ and on the mass parameters $M_\Phi$, $M_\Delta$ and $\mu$. The trilinear coupling $\mu$, which breaks lepton number, induces the triplet vev, $v_t\simeq\mu v_d^2/(\sqrt2M_\Delta^2)$ for $M_\Delta\gg v_d$, so that a small $v_t$ is natural for a heavy triplet or a small $\mu$, which can be technically natural as lepton number is restored for $\mu=0$. Of the 10 real fields, three are absorbed by the gauge bosons, and the physical spectrum consists of seven states: two CP--even neutral states $h$ and $H$, one CP--odd state $A$, a pair of singly--charged $H^\pm$ and a pair of doubly--charged $H^{\pm\pm}$ Higgs bosons. Since $v_t\ll v_d$, the mixing between the doublet and the triplet is small and the lighter $h$ state is SM--like, while the other states are mostly triplets. Their masses are approximately given by $M_\Delta^2$ plus terms proportional to $\lambda_4v_d^2$, which lead to the characteristic equal spacing of the squared masses,
\bea
M_{H^{\pm\pm}}^2-M_{H^\pm}^2\simeq M_{H^\pm}^2-M_{H,A}^2\simeq-{\lambda_4}v_d^2/4\, ,
\label{eq:HTM-spacing}
\eea
so that, depending on the sign of $\lambda_4$, the doubly--charged state is the heaviest or the lightest of the triplet--like states. The neutrino Yukawa interactions, ${\cal L}\supset -Y_\nu^{ij}L_i^TCi\sigma_2\Delta L_j+{\rm h.c.}$, give the neutrino mass matrix $m_\nu=\sqrt2\,Y_\nu v_t$: the flavor structure of the couplings of $H^{\pm\pm}$ to charged leptons is thus directly related to the neutrino masses and mixing angles, a unique feature of this model.

The complete set of tree--level unitarity constraints and of the exact conditions for the potential to be bounded from below in all field directions have been derived in Ref.~\cite{Arhrib:2011uy}. Combined, they delineate the allowed parameter space: saturating the unitarity bounds, the mass of the lighter CP--even state $h$ is bounded from above, $M_h\lsim0.7$--1 TeV, while the other states can be as heavy as several tens of TeV. Two regimes appear, depending on whether the parameter $\mu$ is above or below a critical value $\mu_c$: in the first one, the triplet--like states are heavy and only the SM--like $h$ state is accessible at the LHC, while in the second one, somewhat overlooked in the literature, most of the Higgs sector is light and the heavier CP--even state $H$ is SM--like~\cite{Arhrib:2011uy}. The electroweak precision data, besides constraining $v_t$ through the $\rho$ parameter, also constrain the mass splittings of eq.~(\ref{eq:HTM-spacing}) to be below about 50 GeV. Lepton flavor violating processes, such as $\mu\to e\gamma$ and $\mu\to3e$, which are mediated by the doubly-- and singly--charged states, constrain the product of the Yukawa couplings and thus, through $m_\nu=\sqrt2Y_\nu v_t$, the region of small $v_t$. Finally, the charged triplet states contribute to the loop--induced $h\to\gamma\gamma$ and $h\to Z\gamma$ decays, and the measured signal strengths constrain the corresponding couplings.

The most spectacular signature of triplet models is the production of doubly--charged Higgs bosons. They are mainly produced in pairs through the Drell--Yan process, $q\bar q\to\gamma^*,Z^*\to H^{++}H^{--}$, with a cross section that depends only on $M_{H^{\pm\pm}}$; the NLO QCD corrections increase it by about 20--30\%, with a residual theoretical uncertainty of 10--15\%~\cite{Muhlleitner:2003me}. Associated production, $q\bar q'\to W^{*}\to H^{\pm\pm}H^\mp$, has a comparable rate, while single production in vector boson fusion, $W^\pm W^\pm\to H^{\pm\pm}$, is proportional to $v_t^2$ and is small in the HTM, but can be important in the Georgi--Machacek model. The decay pattern is controlled by $v_t$: for $v_t\lsim0.1$ MeV, the Yukawa couplings are large and $H^{\pm\pm}$ decays into same--sign lepton pairs, $H^{\pm\pm}\to\ell^\pm\ell^\pm$, with branching ratios fixed by the neutrino mass matrix; for larger $v_t$, the decay into same--sign $W$ bosons, $H^{\pm\pm}\to W^\pm W^\pm$, dominates; and, if the mass splitting is sizable, the cascade decays $H^{\pm\pm}\to H^\pm W^{\pm*}$ can be important. The searches with the full Run~II data have excluded doubly--charged Higgs bosons decaying into light lepton pairs up to masses of about 1.1 TeV~\cite{ATLAS:2022pbd}, and those decaying into $W$ boson pairs up to about 350 GeV~\cite{ATLAS:2021jol}. In the Georgi--Machacek model, the custodial fiveplet states, including $H_5^{\pm\pm}$, are searched for in vector boson fusion and in the same--sign $WW$ scattering final states, which constrain the triplet vev as a function of their mass.

Finally, triplet fields can also be added to a 2HDM, for instance to embed the type II seesaw mechanism in a model with two Higgs doublets, as is the case in left--right symmetric models~\cite{TypeIIseesaw_5,TypeIIseesaw_3,TypeIIseesaw_2,Lazarides:1980nt}. The phenomenology then combines the features of the 2HDM discussed in \S\ref{sec:2.2} and those of the triplet sector, with in particular additional mixing among the charged states.

\begin{figure}[!h]
\centerline{\hspace*{-6mm}
\includegraphics[height=0.46\textwidth]{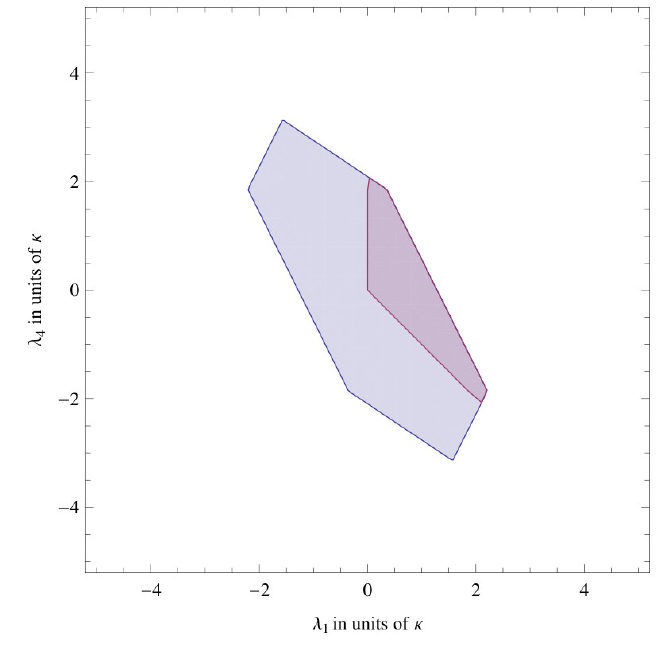}
\includegraphics[height=0.45\textwidth]{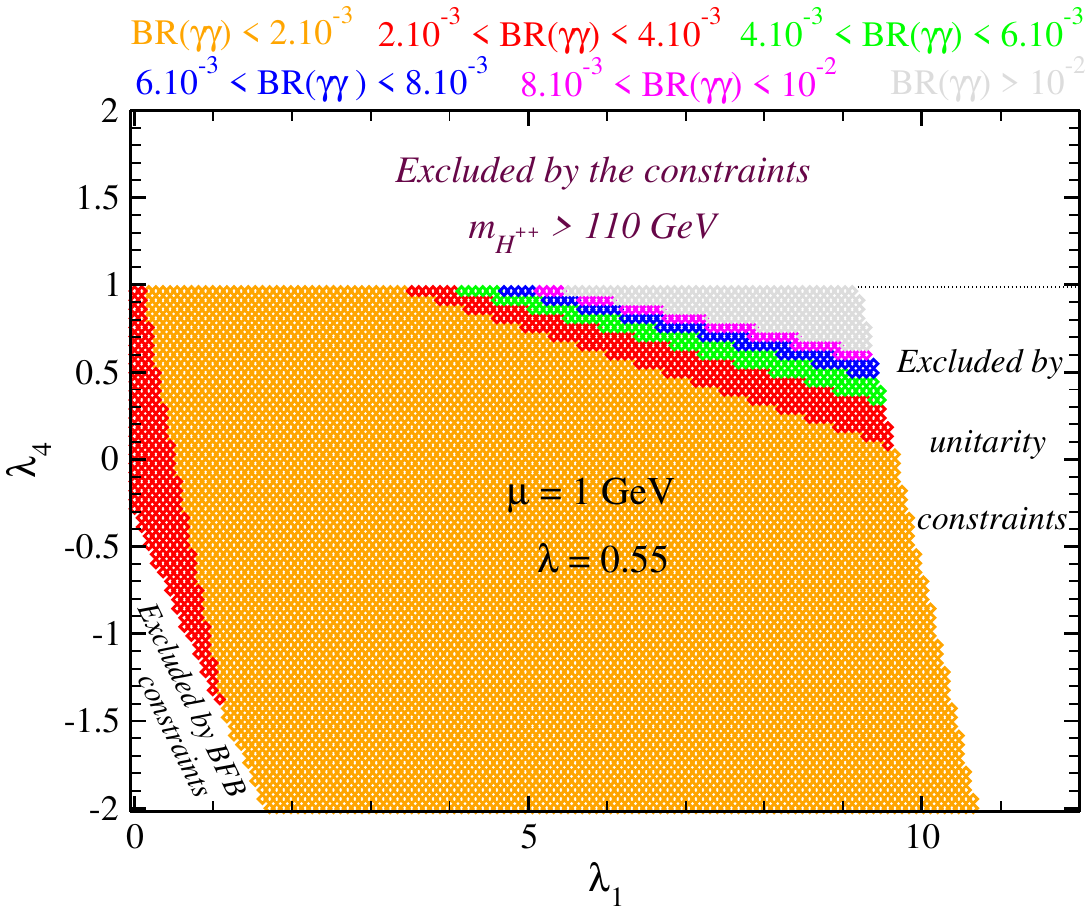}
}
\vspace*{-.2mm}
\caption{Left: a section of the domain of the couplings $(\lambda_1,\lambda_4)$ of the HTM allowed by perturbative unitarity (blue) and by unitarity together with the boundedness from below conditions (red), for $\lambda=\lambda_2=\lambda_3=0$. Right: the branching ratio of $h\to\gamma\gamma$ (color code) in the $(\lambda_1,\lambda_4)$ plane for $\lambda=0.55$, $\lambda_3=2\lambda_2=0.2$ and $v_t=\mu=1$ GeV, with an SM--like $h$ boson of mass $M_h\approx127$ GeV; the white regions are excluded by unitarity, boundedness from below and the lower bounds $M_{H^\pm}\gsim80$ GeV and $M_{H^{\pm\pm}}\gsim110$ GeV~\cite{Arhrib:2011uy}.}
\label{fig:HTM-unitarity}
\vspace*{-.2mm}
\end{figure}

 The constraints on the scalar potential of the HTM are illustrated in Fig.~\ref{fig:HTM-unitarity}. The left panel shows a section of the domain of the couplings $\lambda_1$ and $\lambda_4$ allowed by perturbative unitarity (blue), and the reduced domain obtained when the boundedness from below conditions are added (red), in the case $\lambda=\lambda_2=\lambda_3=0$~\cite{Arhrib:2011uy}. The right panel shows the same plane in a realistic configuration, with $\lambda=0.55$, $\lambda_3=2\lambda_2=0.2$ and $v_t=\mu=1$ GeV, in which the lightest CP--even state $h$ is SM--like with a mass close to the observed value, $M_h\approx127$ GeV. Here, all the constraints are imposed simultaneously: unitarity, which excludes the region of large $\lambda_1$, boundedness from below, which excludes the region of small $\lambda_1$ and negative $\lambda_4$, and the lower bounds on the masses of the singly and doubly charged Higgs bosons, the latter, $M_{H^{\pm\pm}}\gsim110$ GeV, excluding the region $\lambda_4\gsim1$. 

The color code gives the branching ratio of the decay $h\to\gamma\gamma$, which receives contributions from the $H^\pm$ and $H^{\pm\pm}$ loops: in most of the allowed region, it remains close to the SM value of about $2\times10^{-3}$, but it can be enhanced by up to a factor of five or more for large and positive values of $\lambda_1$ and $\lambda_4$, where the charged Higgs states are light and their couplings to $h$ large~\cite{Arhrib:2011uy}. The measurement of the $h\to\gamma\gamma$ rate at the LHC, which agrees with the SM prediction, thus excludes this corner of the parameter space.

\begin{figure}[!h]
\vspace*{-8mm}
\centerline{\hspace*{-2mm}
\begin{minipage}[c]{0.5\textwidth}\centering\includegraphics[width=\textwidth]{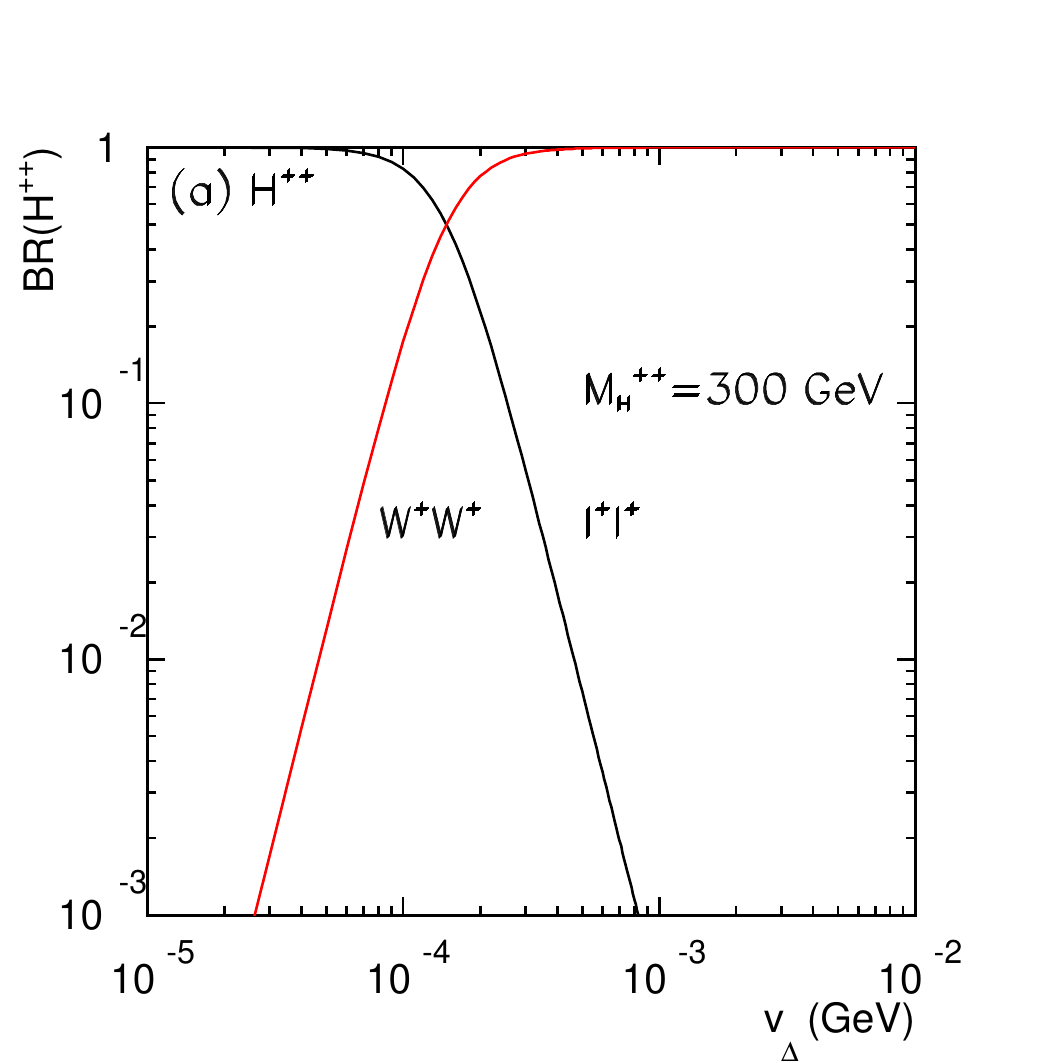}\end{minipage}
\hspace*{-11mm}
\begin{minipage}[c]{0.6\textwidth}\centering\includegraphics[width=\textwidth]{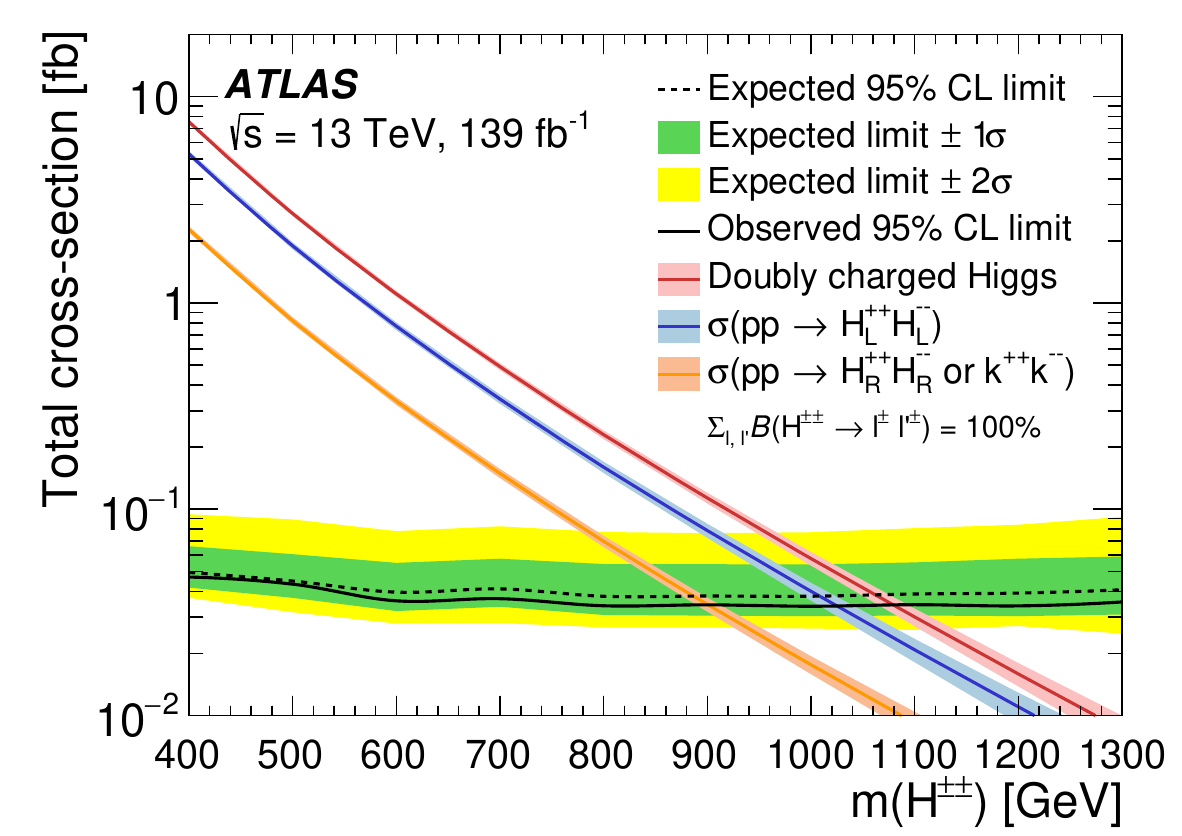}\end{minipage}
}
\vspace*{-,2mm}
\caption{Left: branching ratios of the doubly charged Higgs boson into like--sign lepton pairs and $W$ boson pairs as a function of the triplet vev $v_\Delta=v_t$ for $M_{H^{++}}=300$ GeV~\cite{Perez:2008ha}. Right: observed and expected 95\%CL upper limits on the $H^{++}H^{--}$ pair production cross section as a function of $m(H^{\pm\pm})$ from the ATLAS search with 139 fb$^{-1}$, compared with the theoretical predictions~\cite{ATLAS:2022pbd}.}
\label{fig:HTM}
\end{figure}

The decay pattern of the $H^{\pm\pm}$ state depends crucially on the triplet vev $v_t$, as illustrated in the left panel of Fig.~\ref{fig:HTM} for $M_{H^{\pm\pm}}=300$ GeV~\cite{Perez:2008ha}: since the couplings to leptons are proportional to the neutrino masses divided by $v_t$, while the couplings to $W$ bosons are proportional to $v_t$, the decays into like--sign lepton pairs dominate for $v_t\lsim10^{-4}$ GeV and those into like--sign $W$ boson pairs for larger values. In the former case, the measurement of the branching ratios into the various lepton flavors would give access to the structure of the neutrino mass matrix.

The doubly charged Higgs bosons are mainly pair produced through the Drell--Yan process, $q\bar q\to H^{++}H^{--}$, with a cross section that depends only on their mass, or in association with a singly charged state, $q\bar q'\to H^{\pm\pm}H^\mp$. ATLAS has searched for the pair production with the subsequent decays into like--sign leptons, in the two--, three-- and four--lepton channels, with the full Run~II data~\cite{ATLAS:2022pbd}. No excess is observed, and the upper limits on the cross section, about 0.05--0.1 fb at high masses, are shown in the right panel of Fig.~\ref{fig:HTM}; assuming equal branching ratios into the six combinations of $e$, $\mu$ and $\tau$ leptons, a doubly charged Higgs boson is excluded for masses below 1080 GeV. In the regime $v_t\gsim10^{-4}$ GeV, the searches in the $W^\pm W^\pm$ channel are less constraining, the limits being of order a few hundred GeV, as discussed above.

\newpage

\clearpage
\section{The Higgs sector in the future: Quo Vadis?}\vspace*{-3mm}
\label{chap:4}

\subsection{The long march into tomorrow's Higgs sector}\vspace*{-2mm}
\label{sec:ESPP}

As discussed in chapter~1, the discovery of the Higgs boson in 2012 completed the SM, and the LHC has since measured the couplings of the new particle to gauge bosons and third--generation fermions at the 5--10\% level and searched for new particles, without finding any sign of the new physics expected at the TeV scale~\cite{BriefingBook,Narain:2022qud}. This success of the SM and the negative quest for any physics beyond it poses numerous questions but they are all almost ``philosophical''. 
 In fact, if there is a question that is central to the field, it is the following: which machine should follow the LHC? 
 
 The answer adopted in Europe in 2026 is that, first, the high--luminosity LHC remains the top priority for the coming decade: after the end of Run~III in June 2026, its Run~IV is planned for 2030, with about 3 ab$^{-1}$ of data per experiment by the early 2040s. After the completion of HL-LHC, the next step should be the Future Circular Collider in a 100 km tunnel around Geneva,  first operating in the $e^+ e^-$ mode and then in the $pp$ mode. Indeed, on 22 May 2026, the CERN Council identified FCC--ee as the preferred next flagship collider of CERN, a descoped version of FCC--ee being the preferred alternative option, with a decision on its construction expected around 2028~\cite{CERNCouncil2026}.  At a later stage, the same tunnel should host a 100 TeV proton-proton collider, the FCC--hh. 

A similar plan has been discussed in China for quite some time \cite{CEPC-SPPCStudyGroup:2015csa,CEPCStudyGroup:2018ghi,CEPC,An:2018dwb,CEPCPhysicsStudyGroup:2022uwl}: the CEPC, a 100 km circular electron--positron collider should be followed by a proton collider (SPPC) with a design very similar to that of the FCC; its approval depends on the Chinese five--year funding cycles and at least in the short term, it is not on the table. 

 This section summarizes the projects that were considered, the physics case that underlies the choice, and the role of the alternatives, in particular the linear electron--positron colliders. It relies on the Physics Briefing Book prepared for the 2026 update of the European Strategy~\cite{BriefingBook}, the accompanying electroweak studies~\cite{BlasEW2026}, the FCC Feasibility Study~\cite{FCCFSR}, and the reports on the muon collider~\cite{MuonCollider} and the linear collider facilities~\cite{LCVision}.

\underline{The high--luminosity LHC}

The high--luminosity upgrade of the LHC (HL--LHC) was already approved by the CERN Council in 2016 as the top priority and confirmed in several updates~\cite{HLLHC,CepedaHLLHC}. Its goal is to increase the integrated luminosity collected by ATLAS and CMS by about a factor of ten compared with the first three runs, to about 3 ab$^{-1}$ per experiment (4 ab$^{-1}$ in the ultimate scenario), at a center--of--mass energy of $13.6$--$14$ TeV.

The upgrade allows the LHC to produce many more collisions without raising the c.m.\ energy. Stronger magnets will squeeze the proton beams much more tightly near the interaction regions, and special ``crab'' cavities will tilt the bunches so that they overlap head--on. The collision rate will also be held steady over each fill, while the protection, cooling and injector systems are reinforced to handle the more intense beams. The ATLAS and CMS detectors will undergo the so--called ``Phase--2'' major upgrades to cope with the new environment.  

The schedule is as follows. After the successful Run~III which ended in June 2026,  a long shutdown is planned  for the installation of the new machine and detector components~\cite{HLLHC}. A Run~IV is then planned to start in mid--2030. It will be followed by a further long shutdown and by Run~V the HL--LHC program extending to the early 2040s, when the 3 ab$^{-1}$ target is expected to be reached. The aim is that FCC--ee would start operation shortly after.

\underline{FCC--ee: the electroweak, Higgs and top factory}

The FCC is a ring of about 91 km in the Geneva area. In its first stage, FCC--ee would collide electrons and positrons at four interaction points, running successively at the $Z$ pole, the $WW$ threshold, the $ZH$ maximum c.m. energy around 240 GeV and the top--pair threshold around 365 GeV, with the order of the runs adjustable to the physics needs~\cite{FCCFSR}.

The $Z$--pole run with several $10^{12}$ $Z$ bosons,  the ``Tera--$Z$'' option, would improve the electroweak precision observables by one to two orders of magnitude over LEP; one estimates an improvement of roughly a factor of 30 compared with a linear collider for observables that depend mainly on the total rate~\cite{BriefingBook}. The $WW$ threshold scan would determine the $W$ mass at the sub--MeV level, and the top threshold scan would measure the top quark mass in a theoretically well--defined scheme, with an uncertainty an order of magnitude below the present one. This matters well beyond the electroweak fit: as discussed in chapter~1, the question of the stability of the electroweak vacuum depends crucially on this measurement. The same $Z$--pole data would also provide a determination of $\alpha_s(M_Z^2)$ at the level of $10^{-4}$, and a unique flavor physics program with billions of $b$ hadrons and $\tau$ leptons~\cite{BriefingBook,BlasEW2026}.

For Higgs physics, FCC--ee would produce more than a million Higgs bosons in the clean environment of Higgs--strahlung, $e^+ e^- \to ZH$~\cite{FCCFSR,FCC:manifesto,FCC:2018byv,Mangano:2018mur}. The recoil mass technique allows the $ZH$ cross section to be measured independently of the Higgs decay modes, and hence the $HZZ$ coupling and, combined with the other channels, the total Higgs width in a model--independent way. Most couplings would be measured with per--mille to percent precision, including couplings out of reach of the LHC. The combination of $Z$--pole, $WW$, Higgs and top measurements in a global fit is expected to probe indirectly new physics at scales of several tens of TeV. This will be reviewed in \S\ref{sec:FCCee}. 

\underline{FCC--hh: the energy frontier}

In its second stage, the same tunnel would host a proton--proton collider at a center--of--mass energy of 84--85 TeV with high superconducting dipole magnets, collecting an integrated luminosity of about 30 ab$^{-1}$~\cite{BriefingBook,FCCFSR}. FCC--hh would extend the direct reach for new heavy particles by a factor of about five over the LHC, to masses of order 10--40 TeV depending on the process. For Higgs physics, its huge production rates give access to rare decays and to ratios of couplings with percent precision, and above all to Higgs pair production: the trilinear self--coupling would be measured with a precision of a few percent, sensitive to modifications of 3--4\% of its SM value~\cite{BriefingBook}. FCC--hh would also give the first sensitivity to the quartic self--coupling through triple Higgs production, and constrain invisible Higgs decays down to branching ratios of about $2 \times 10^{-4}$. The combination of FCC--ee and FCC--hh is seen as the program with the broadest and deepest physics reach in all areas considered. These prospects will be discussed in some detail in \S \ref{sec:FCChh}.

\underline{Linear electron--positron colliders and other discussed options}

Linear colliders were the traditional answer to the Higgs factory question before the LHC, and they remain the main alternative to a circular machine. Their strengths are the possibility of extending the energy in stages, polarized beams, and a much lower synchrotron radiation; their weakness is a lower luminosity at low energies, in particular at the $Z$ pole.

The ILC, a superconducting linear collider at 250 GeV upgradable to higher energies, has been proposed for realization in Japan for more than a decade but it has not yet been approved~\cite{ILC:2013jhg,Bambade:2019fyw,LCVision,Accomando:1997wt,Asner:2013psa}. At CERN, a Linear Collider Facility (LCF) has been proposed, based on the same technology, starting at 250 GeV and extendable to 550 GeV and possibly 1 TeV, with polarized beams ($\pm 80\%$ for electrons, $\pm 30\%$ for positrons). Another project, CLIC, based on a two--beam acceleration scheme with normal--conducting high--gradient structures, would start at 380 GeV and could be extended to 1.5 and 3 TeV. Both options can also operate at the $Z$ pole, with a much smaller luminosity than FCC--ee.

The higher energies are their main asset: above 500 GeV, linear colliders access the trilinear Higgs coupling directly through double Higgs--strahlung and $WW$ fusion into two Higgs bosons, measure the top Yukawa coupling in $e^+e^-\to t\bar t H$, and probe heavier new particles with the polarized beams. Also discussed is the $\gamma\gamma$ option, in which laser photons are back--scattered off the electron beams to produce high--energy photon collisions; $s$--channel Higgs production in $\gamma \gamma\to H$ would give direct access to the $H\gamma\gamma$ coupling and to the CP properties of the Higgs boson through the photon polarizations, and the same facility could host $e^- e^-$ and $e\gamma$ collisions~\cite{LCVision}. For Higgs physics at 250 GeV, however, the circular colliders deliver several times more Higgs bosons per unit time: LEP3, for instance, would yield roughly and order of magnitude more Higgs bosons than the 250 GeV linear collider, and FCC--ee considerably more~\cite{BriefingBook}.


Several other projects have been actively discussed \cite{BriefingBook}. LEP3 would install an electron--positron collider up to about 230 GeV in the LHC tunnel after the HL--LHC, a lower--cost Higgs factory with a more limited program. The LHeC would collide a 50 GeV electron beam from a new energy--recovery linac with the 7 TeV LHC protons, with a strong program in parton distributions and QCD and a complementary Higgs program. 
The muon collider~\cite{MuonCollider} is the most ambitious option for the energy frontier. Since muons radiate much less than electrons, a circular muon collider could reach 10 TeV in a relatively compact ring, with an effective energy reach comparable to a 100 TeV hadron collider for many processes. At 10 TeV with 10 ab$^{-1}$, it would produce millions of Higgs bosons through VBF and measure the trilinear coupling with a precision comparable to FCC--hh. It nevertheless faces major technological challenges and first collisions cannot be envisaged before the 2050s or later.

\underline{In summary.}  As long as the CEPC in China and the ILC in Japan await a firm commitment, Europe and CERN have the lead for the machine of the future, and they have made a clear choice: first the high--luminosity LHC to finalize the LHC program, then the FCC--ee as a precision electroweak, Higgs, flavor and top factory, and then the FCC--hh as the energy--frontier machine (in the same tunnel to follow the successful LEP to LHC transition) , a program extending into the 2070s and beyond~\cite{BriefingBook}. The argument is that FCC--ee offers the best precision on the Higgs couplings and electroweak observables, while preparing the infrastructure for the highest--energy hadron collider which will explore the next, and hopefully rich,  energy domain. The linear colliders remain a credible alternative, or a complementary path if the FCC is not approved, with their strength in energy upgrades, polarization and the $\gamma\gamma$ option; the muon collider is a promising long--term route to multi--TeV lepton collisions but needs a vigorous R\&D effort.

For the Higgs physics discussed in our review, the conclusions are clear~\cite{CepedaHLLHC,deBlas:2019rxi}. The determination of the Higgs properties and some important SM parameters with an extremely high accuracy are within the reach of the FCC--ee, after precise measurements at HL--LHC; important issues such as the Higgs self--couplings, the key to the shape of the scalar potential, would be resolved  with great confidence at FCC--hh or at higher energy lepton colliders. Nobody knows what nature has in store for us in the multi-10 TeV energy domain, but FCC-hh will certainly probe it and provide an answer.   Hence, the road to a complete exploration of EWSB and the Higgs sector is mapped out; it is long, but it is well defined.

\clearpage


\subsection{The high--luminosity LHC}
\label{sec:HLLHC}

The high--luminosity phase of the LHC (HL--LHC) is the next step of the LHC program and, for the coming two decades, the only collider at the energy frontier. Its physics potential for the Higgs sector has been assessed in several stages. Early projections were made by the ATLAS and CMS collaborations on the basis of the Run~I results~\cite{ATLAS:2014HLproj,HLLHC-earlier}. The center--of--mass energy will be $\sqrt s=14$ TeV, and the nominal integrated luminosity 3 ab$^{-1}$ per experiment, with an ultimate goal of 4 ab$^{-1}$; the 2025 projections consider 3 ab$^{-1}$ and an intermediate scenario of 2 ab$^{-1}$ of data good for physics analyses~\cite{ATLAS:2025HLLHC}. About 380 million Higgs bosons will be produced in ATLAS and CMS together with 3 ab$^{-1}$ each~\cite{ATLAS:2025HLLHC}, compared to about 15 million with the full Run~II data.

A comprehensive reappraisal, based on the Run~II analyses and on the detector performance targets of the upgrade technical design reports, was then performed and is summarized in the report of the HL/HE--LHC working group on Higgs physics~\cite{CepedaHLLHC} and in the general Yellow Report~\cite{Dainese:2019rgk,ATLAS:2019mfr}, 
which were preceded by the individual ATLAS and CMS projections~\cite{ATL-PHYS-PUB-2018-054,CMS-PAS-FTR-18-011}; it was complemented by the ATLAS and CMS contribution to the Snowmass 2022 process~\cite{CMS:2022cju}. Most recently, for the 2026 update of the European Strategy initiative, the ATLAS and CMS collaborations have jointly updated a selected set of projections on the basis of the full Run~II analyses and of the improvements expected in Run~III~\cite{ATLAS:2025HLLHC}, with supporting documents from both collaborations~\cite{ATLAS_PUBNOTE_H,CMS_PAS_H}.

In this subsection, we summarize the expectations for Higgs physics at the HL--LHC, using these most recent projections whenever available and the results of the 2019 report otherwise; the measurements at the LHC to date, on which these projections are based, have been discussed in \S\ref{sec:1.4}, to which we refer for details. Only the 14 TeV HL--LHC will be considered, the high--energy upgrade of the LHC at 27 TeV discussed in Ref.~\cite{CepedaHLLHC} having been abandoned.

\subsubsection{The standard Higgs boson at the HL-LHC}
\label{sec:HLLHC-setup}

~~~~\underline{The machine and the detectors}. 

After the completion of Run~III at $\sqrt s=13.6$ TeV, which is expected to deliver more than 170 fb$^{-1}$ per experiment~\cite{ATLAS:2025HLLHC}, the LHC will undergo a long shutdown during which the HL--LHC upgrade will be installed, with operation foreseen to start around 2030 and to last for about a decade. The key ingredients of the upgrade are new high--field superconducting focusing magnets based on Nb$_3$Sn technology and crab cavities near the interaction points, which will allow the instantaneous luminosity to be leveled at $5$--$7.5\times10^{34}$ cm$^{-2}$s$^{-1}$, i.e.\ five to seven times the LHC design value. 

The price to pay for the high luminosity is an average of 140 to 200 simultaneous $pp$ interactions per bunch crossing (pile--up), compared to 30--60 in Run~II and Run~III. To cope with these conditions, both ATLAS and CMS are being substantially upgraded: new all--silicon inner trackers with extended pseudorapidity coverage up to $|\eta|\approx4$, new timing detectors for minimum ionizing particle allowing to separate the pile--up vertices in time, a new high--granularity endcap calorimeter in CMS, new trigger systems with tracking information at the first level and higher rates, and upgraded readout electronics. etc. These upgrades are expected to more than compensate for the effects of pile--up, and to improve the performance for several Higgs channels like, for instance, for dimuons~\cite{ATLAS:2025HLLHC}. 

\underline{Systematic uncertainties, theoretical predictions and extrapolations}. 

Most of the projections that we will discuss here are obtained by extrapolating the existing Run~II analyses, scaling the signal and background yields to the HL--LHC luminosity and to the 14 TeV cross sections, and accounting for the upgraded detector performance; some are based on detailed, fast or parametric simulations of the upgraded detectors~\cite{CepedaHLLHC}. Since many measurements will be limited by systematic uncertainties, their treatment is crucial, and two main scenarios have been considered. In the scenario S1, all systematic uncertainties are kept at their Run~II values. In the scenario S2, the theoretical uncertainties are reduced by a factor of two and the experimental systematic uncertainties are scaled with the integrated luminosity, down to minimal values set by the expected performance of the upgraded detectors, while the uncertainties due to the limited Monte Carlo statistics are neglected~\cite{CepedaHLLHC,ATLAS:2025HLLHC}. The 2025 update adopts S2 as the baseline, and introduces a scenario S3 that includes the improvements in object reconstruction already demonstrated in recent analyses, such as better $b$--jet tagging and hadronic $\tau$ reconstruction~\cite{ATLAS:2025HLLHC}.

\begin{table}[!h]
\vspace*{-.1mm}
\centering
\renewcommand{\arraystretch}{1.4}
\setlength{\tabcolsep}{2.9pt}
{
\begin{tabular}{|l|c|c|c|cc||l|c|c|c|cc|}\hline
 & $\sigma$ [pb] & scale & {\small PDF+}$\alpha_s$ & S1[\%] & S2[\%] &
 & $\sigma$ [pb] & scale & {\small PDF+}$\alpha_s$ & S1[\%] & S2[\%] \\ \hline
ggF & 55.22 & $^{+4.0}_{-3.8}$ & $\pm3.2$ & $^{+5.1}_{-5.0}$ & $^{+2.6}_{-2.5}$ &
$t\bar tH$ & 0.613 & $^{+6.0}_{-9.2}$ & $\pm3.5$ & $^{+7.0}_{-9.8}$ & $^{+3.5}_{-4.9}$ \\
VBF & 4.260 & $^{+0.5}_{-0.3}$ & $\pm2.1$ & $\pm2.1$ & $\pm1.1$ &
$b\bar bH$ & 0.58 & -- & -- 
& $^{+20}_{-24}$ & $^{+10}_{-12}$ \\
$WH$ & 1.498 & $\pm0.5$ & $\pm1.4$ & $\pm1.4$ & $\pm0.7$ &
$tH$ & 0.090 & $^{+6.4}_{-14.7}$ & $\pm3.6$ & $^{+7.3}_{-15.1}$ & $^{+3.7}_{-7.6}$ \\
$ZH$ & 0.981 & $^{+3.6}_{-2.9}$ & $\pm1.9$ & $^{+4.1}_{-3.5}$ & $^{+2.0}_{-1.8}$ &
$HH$ & 0.0367 & $^{+2.1}_{-4.9}$ & $\pm3.0$ & $^{+3.7}_{-5.8}$ & $^{+1.8}_{-2.9}$ \\ \hline
\end{tabular}}
\caption{SM Higgs production cross sections at the LHC with $\sqrt s\!=\!14\;$TeV for $M_H\!=\!125.09\;$GeV, as recommended by the LHC Higgs Working Group~\cite{CepedaHLLHC}, with the scale and PDF+$\alpha_s$ uncertainties and their sum in quadrature, as presently estimated (scenario S1) and halved as assumed in the scenario S2. The gluon--fusion cross section is the N$^3$LO+N$^3$LL+LL$x$ result of Ref.~\cite{CepedaHLLHC} with the PDF+$\alpha_s$ uncertainty of the YR4 recommendation; the $ZH$ cross section includes the loop--induced $gg\to ZH$ contribution ($0.145$ pb), the $tH$ cross section is that of $tH+\bar tH$ production, and $HH$ refers to gluon fusion, with the scale uncertainty including the top--mass effects. 
}
\vspace*{-1mm}
\label{tab:HLLHC-xs14}
\end{table}

The halving of the theoretical uncertainties in S2 relies on the progress in the calculation of the Higgs production cross sections and decay branching ratios discussed in chapter~1, for instance the N$^3$LO predictions for gluon fusion and the inclusion of the electroweak corrections, and on the reduction of the PDF uncertainties that the HL--LHC data themselves will allow, by a factor of two to three for the gluon luminosity relevant for Higgs production~\cite{CepedaHLLHC}. As past experience has shown that the actual precision of the measurements generally exceeds the projections, the S2 and S3 scenarios should be considered as conservative targets~\cite{ATLAS:2025HLLHC}. Finally, the projections generally assume the same performance for the two experiments, and they are combined assuming fully correlated theoretical uncertainties.

\underline{Higgs production and decay channels}. 

The main Higgs measurements at the HL--LHC will be made in the five production modes discussed in chapter~1, gluon fusion, VBF, $WH$, $ZH$ and $t\bar tH$ production, as well as in the rarer associated production with a single top quark, and in the decays $H\to\gamma\gamma$, $ZZ^*\to4\ell$, $WW^*$, $\tau^+\tau^-$ and $b\bar b$. The large data sample will make it possible to measure the rare decays $H\to\mu^+\mu^-$ and $H\to Z\gamma$, which are currently at the level of evidence and statistically limited: their signal strengths are expected to be measured with a precision of about 6\% and 14\%, respectively, as shown in Table~\ref{tab:HLLHC-rare}~\cite{ATLAS:2025HLLHC}. The decay into charm quarks, searched for in $VH$ production with charm tagging, should reach a significance of about $1.6\sigma$ for the combination of ATLAS and CMS, as indicated in Table~\ref{tab:HLLHC-rare}, which translates into the constraint $|\kappa_c|<1.5$ at 95\%CL on the charm Yukawa coupling, a 30\% improvement over the 2019 projection~\cite{ATLAS:2025HLLHC}. The Yukawa couplings of the light quarks will be probed in several complementary ways~\cite{CepedaHLLHC}: through inclusive searches with charm and, possibly, strange quark tagging, a combination with LHCb further improving the constraint on $\kappa_c$; through the exclusive decays into a meson and a photon, $H\to J/\psi\,\gamma$, $\phi\,\gamma$ and $\rho\,\gamma$, which are however expected to give only weak bounds ; and, indirectly, through the shape of the $p_T^H$ distribution and the charge asymmetry in $W^\pm H$ production.
 Lepton--flavor violating decays such as $H\to e\mu$, $e\tau$ and $\mu\tau$ and exotic decays will be searched for with high sensitivity. 
 
 Beyond inclusive rates, the cross sections will be measured differentially, both in fiducial regions and in the simplified template cross section framework discussed in chapter~1. The Higgs transverse momentum spectrum in the combined $\gamma\gamma$ and $4\ell$ channels is expected to be measured with uncertainties of about 4\% at low $p_T^H$ to 8\% in the highest bins in S2~\cite{CepedaHLLHC}, and the high--$p_T^H$ region, which is particularly sensitive to new heavy particles in the gluon--fusion loop or to modified $HVV$ couplings, will be accessible: the uncertainty on the ggF $H\to\gamma\gamma$ cross section for $p_T^H>650$ GeV is projected to be about 80\%, while those of boosted $WH$ and $ZH$ production with $H\to b\bar b$ and $p_T^V>600$ GeV should reach 19\% and 22\%, respectively~\cite{ATLAS:2025HLLHC}. The shapes of the $p_T^H$ spectrum also give indirect access to the light quark Yukawa couplings.

\begin{table}[!h]
\centering
\renewcommand{\arraystretch}{1.1}
\begin{tabular}{|l|ccc|}\hline
3 ab$^{-1}$ & $H\to Z\gamma$ & $H\to\mu\mu$ & $H\to c\bar c$ \\ \hline
ATLAS & 17\% & 11\% & -- \\
CMS & 19\% & 7.0\% & -- \\
ATLAS+CMS & 14\% & 5.9\% & $1.6\sigma$ \\ \hline
\end{tabular}
\caption{Projected uncertainties on the $H\to Z\gamma$ and $H\to\mu\mu$ signal strengths for ATLAS, CMS and their combination with 3 ab$^{-1}$ per experiment in the scenario S2, and expected significance of the $q\bar q \to VH$ with $H\to c\bar c$ signal for the ATLAS+CMS combination~\cite{ATLAS:2025HLLHC}.}
\label{tab:HLLHC-rare}
\vspace*{-7mm}
\end{table}

\subsubsection{Measurements of the SM Higgs boson}\vspace*{-2mm}
\label{sec:HLLHC-SM}

~~~~\underline{The measurements of the Higgs couplings}. 

\begin{figure}[!h]
\centering
\begin{minipage}[c]{0.48\textwidth}\centering\includegraphics[width=\textwidth]{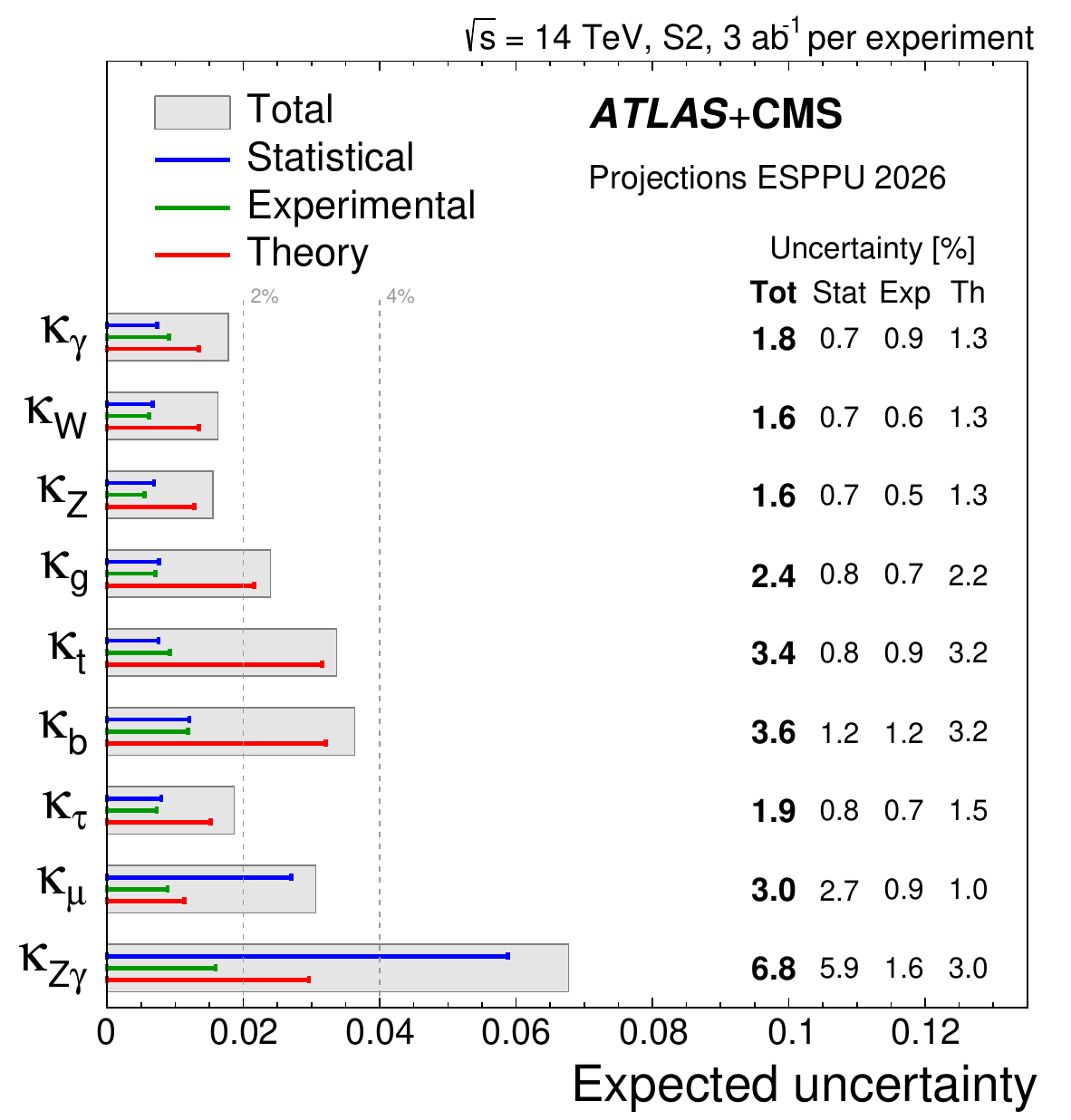}\end{minipage}\hfill
\begin{minipage}[c]{0.48\textwidth}\centering\includegraphics[width=\textwidth]{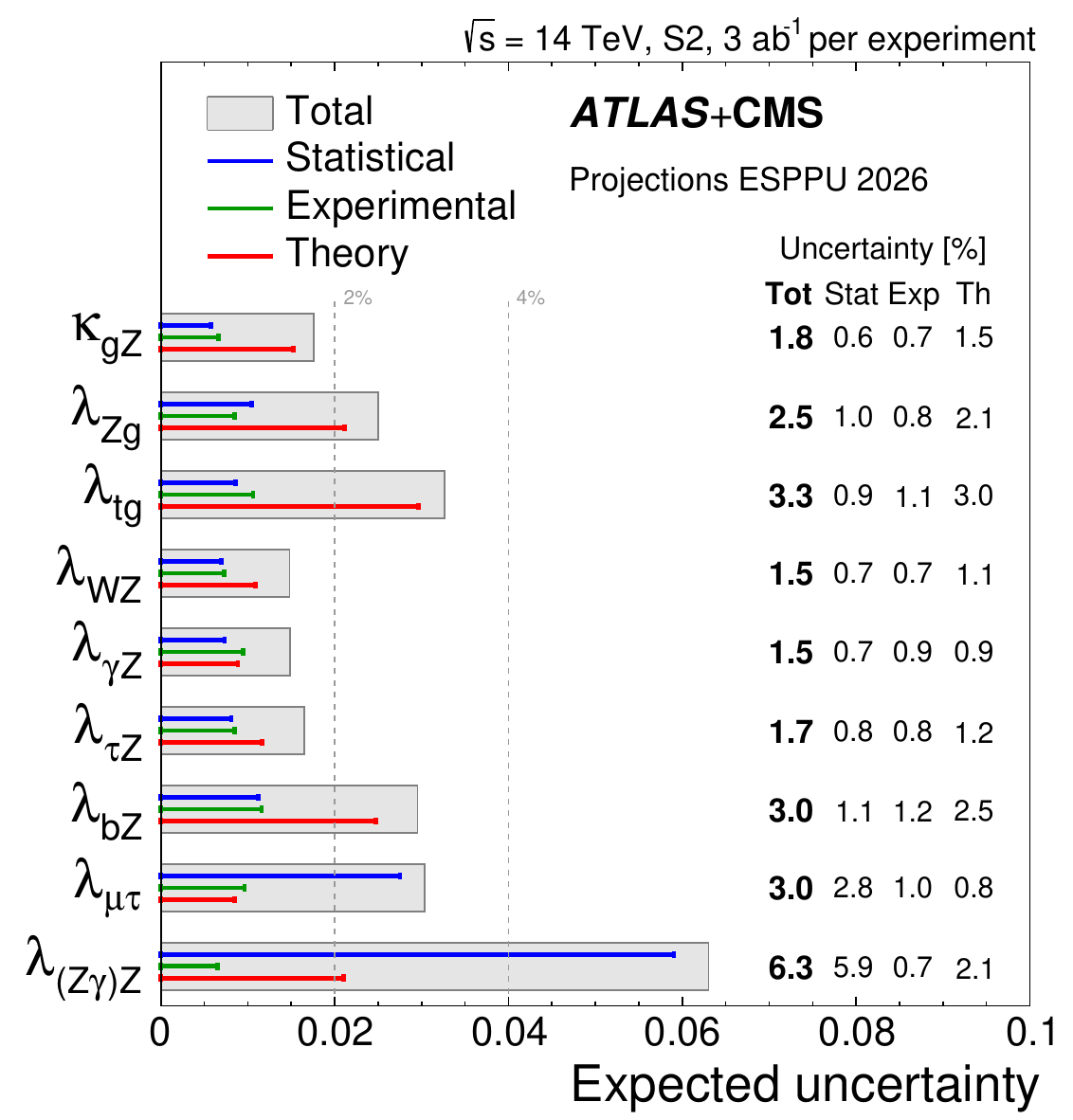}\end{minipage}
\caption{Projected uncertainties on the Higgs coupling modifiers (left) and on their ratios (right) from the combination of ATLAS and CMS with 3 ab$^{-1}$ per experiment, in the scenario S2 and assuming that the Higgs boson decays only into SM particles~\cite{ATLAS:2025HLLHC}.}
\label{fig:HLLHC-kappa}
\end{figure}

The projected precision on the Higgs couplings is expressed in the $\kappa$ framework discussed in chapter~1. In the 2025 update, the most recent ATLAS projections based on the full Run~II analyses of channels like $H\to\gamma\gamma$, $Z\gamma$, $\mu\mu$, $VH\to b\bar b$ and $\tau\tau$, have been combined with the previous ones for the other channels, and with the CMS projections; the combination is performed separately for each coupling modifier, assuming no decays into beyond the SM particles and a SM total width~\cite{ATLAS:2025HLLHC}. The resulting precision with 3 ab$^{-1}$ per experiment in the scenario S2 is shown in Fig.~\ref{fig:HLLHC-kappa} (left). The main couplings, $\kappa_W, \kappa_Z, \kappa_\gamma, \kappa_g, \kappa_t, \kappa_b$ and $\kappa_\tau$, will be measured with a precision between 1.6\% and 3.6\%, while the precision on $\kappa_\mu$ and $\kappa_{Z\gamma}$ will reach about 3\% and 7\%, respectively~\cite{ATLAS:2025HLLHC}. This represents an improvement by a factor of two to four compared with the precision achieved with the full Run~II data; see \S\ref{sec:1.4.1}. For most couplings, the theoretical uncertainties are dominant, even after their halving in S2, and a further reduction of these uncertainties would significantly improve the precision; the rare channels $\mu\mu$ and $Z\gamma$ remain statistically limited.

To eliminate the dependence on the total Higgs width and to cancel common systematic uncertainties, ratios of coupling modifiers can be measured, normalized to the reference parameter $\kappa_{gZ}=\kappa_g\kappa_Z/\kappa_H$, which corresponds to the very precisely measured $gg\to H\to ZZ$ rate; they are shown in Fig.~\ref{fig:HLLHC-kappa} (right). Ratios such as $\kappa_\gamma/\kappa_Z$, which probes new charged particles in the $H\gamma\gamma$ loop, and $\kappa_t/\kappa_g$, which probes new colored particles in the $ggH$ loop, can be determined at the percent level, with 1.4\% and 3.4\% precision, respectively, according to the 2019 report~\cite{CepedaHLLHC}. Compared with the earlier projections, the precision on $\kappa_\mu$ and $\kappa_{Z\gamma}$ improves by about 30\%, thanks to the more refined analyses of the full Run~II data, while the other couplings show small changes, as they are dominated by the assumed theoretical uncertainties~\cite{ATLAS:2025HLLHC}.

\begin{figure}[!h]
\centering
\begin{minipage}[c]{0.48\textwidth}\centering\includegraphics[width=\textwidth]{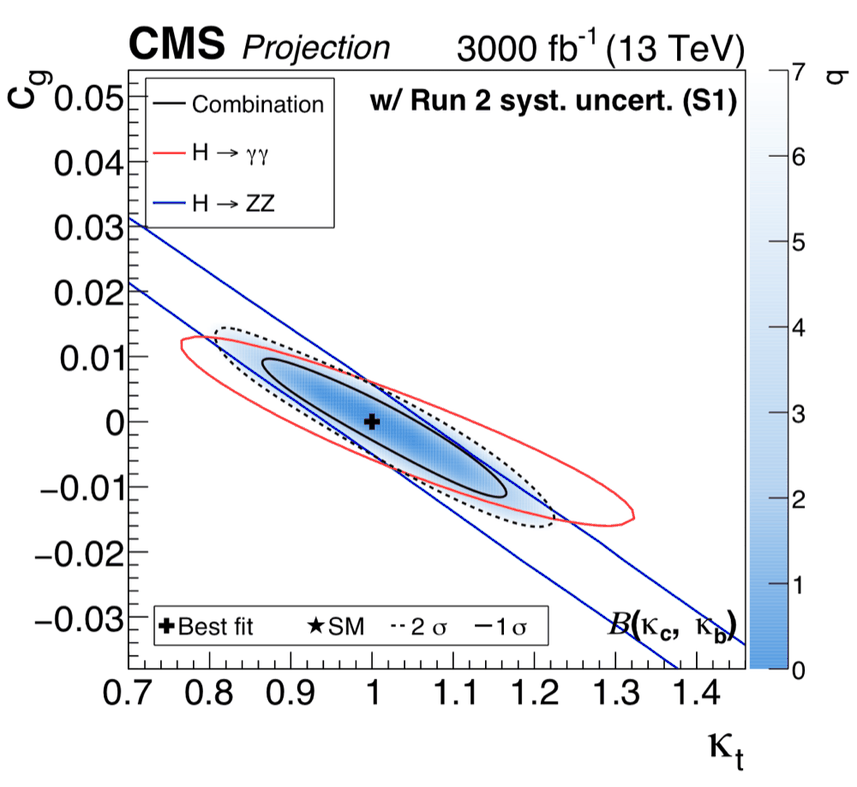}\end{minipage}\hfill
\begin{minipage}[c]{0.48\textwidth}\centering\includegraphics[width=\textwidth]{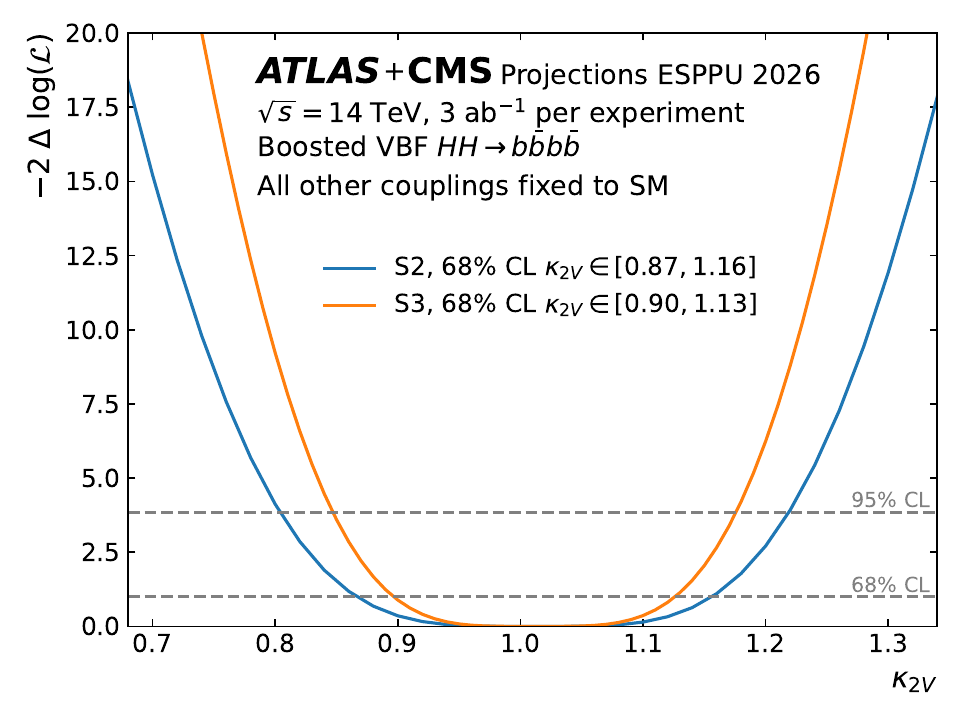}\end{minipage}
\vspace*{-2mm}
\caption{Left: projected simultaneous constraints on $\kappa_t$ and on the anomalous Higgs--gluon coupling $c_g$ from the CMS $p_T^H$ spectrum with 3 ab$^{-1}$ in the scenario S1, assuming SM--like coupling dependence of the branching ratios~\cite{CepedaHLLHC}. Right: ATLAS+CMS projections for $\kappa_{2V}$ with 2 and 3 ab$^{-1}$ in the scenarios S2 and S3~\cite{ATLAS:2025HLLHC}.}
\label{fig:HLLHC-ktcg}
\vspace*{-2mm}
\end{figure}

The couplings can also be constrained using the shape of the differential distributions, in particular the Higgs transverse momentum spectrum, and not only the overall rates. An example from the 2019 report is shown in the left panel of Fig.~\ref{fig:HLLHC-ktcg}, where the CMS projections of the $p_T^H$ spectrum with 3 ab$^{-1}$ in the scenario S1, i.e.\ with the systematic uncertainties of the Run~II analyses, are used to constrain simultaneously the top Yukawa coupling modifier $\kappa_t$ and an anomalous point--like coupling of the Higgs boson to gluons, $c_g$, which would be generated by new heavy colored particles~\cite{CepedaHLLHC}. Assuming that the branching ratios scale with the couplings as in the SM, the heavy--top limit, the point $(\kappa_t=0,c_g\approx1/12)$ in which the gluon--fusion process is generated by a point--like interaction, is excluded, i.e.\ the top quark loop can be resolved. This conclusion holds, although less significantly, when the branching ratios are left free so that only the shape of the spectrum is used~\cite{CepedaHLLHC}.

When the assumption of a SM total width is relaxed, the coupling measurements must be complemented by a constraint on the Higgs width or on its non--SM decays. In global fits allowing for invisible and undetected decays, with the assumption $\kappa_V\leq1$, the precision on the couplings degrades only slightly, and the branching ratio into undetected final states can be bounded at the level of a few percent~\cite{CepedaHLLHC}. The coupling measurements at the HL--LHC can also be interpreted in the SMEFT framework in which they constrain the Wilson coefficients of the dimension--six operators involving the Higgs field, together with the electroweak and top--quark measurements; in this framework, the differential measurements at high transverse momentum and the diboson processes play an important role~\cite{CepedaHLLHC}.

Note that, interestingly, the VBF production of Higgs pairs gives access to the quartic $HHVV$ coupling, parameterized by $\kappa_{2V}$, as discussed in \S\ref{sec:1.3.4}. The combined projection, dominated by the boosted VBF $HH\to b\bar bb\bar b$ channel, gives a precision of about 13\% on $\kappa_{2V}$ with 3 ab$^{-1}$ in S2~\cite{ATLAS:2025HLLHC}, as shown in the right panel of Fig.~\ref{fig:HLLHC-ktcg}, where the projections with 2 and 3 ab$^{-1}$ in the S2 and S3 scenarios are displayed. The scattering of longitudinally polarized vector bosons, which tests the unitarization of the $VV$ scattering amplitudes by the Higgs boson, will be also observed.

\underline{The Higgs mass and total decay width}. 

\begin{figure}[!h]
\centering
\begin{minipage}[c]{0.40\textwidth}\centering\includegraphics[width=\textwidth]{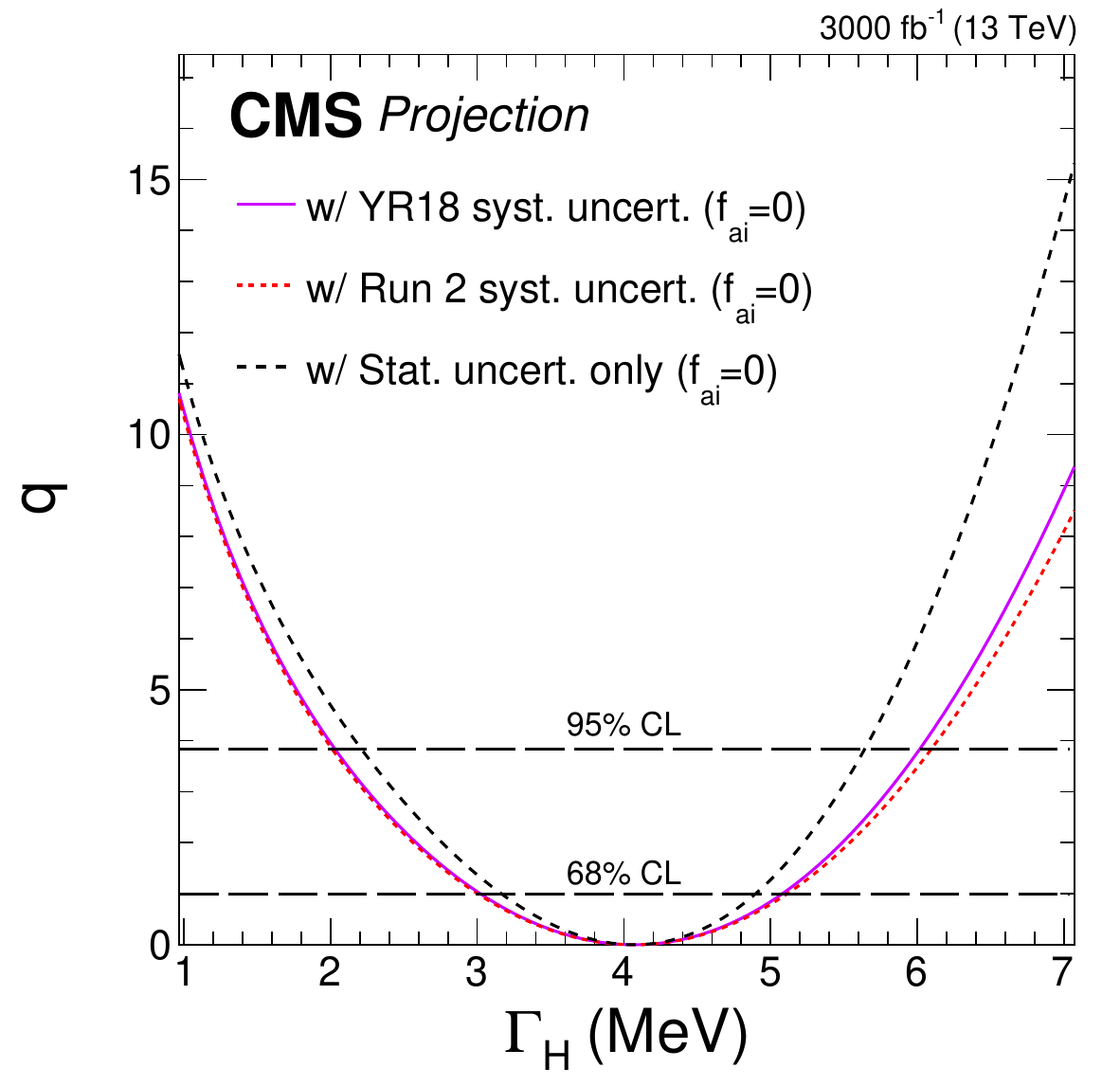}\end{minipage}\hfill
\begin{minipage}[c]{0.57\textwidth}\centering\includegraphics[width=\textwidth,trim=1mm 1mm 11mm 8mm,clip]{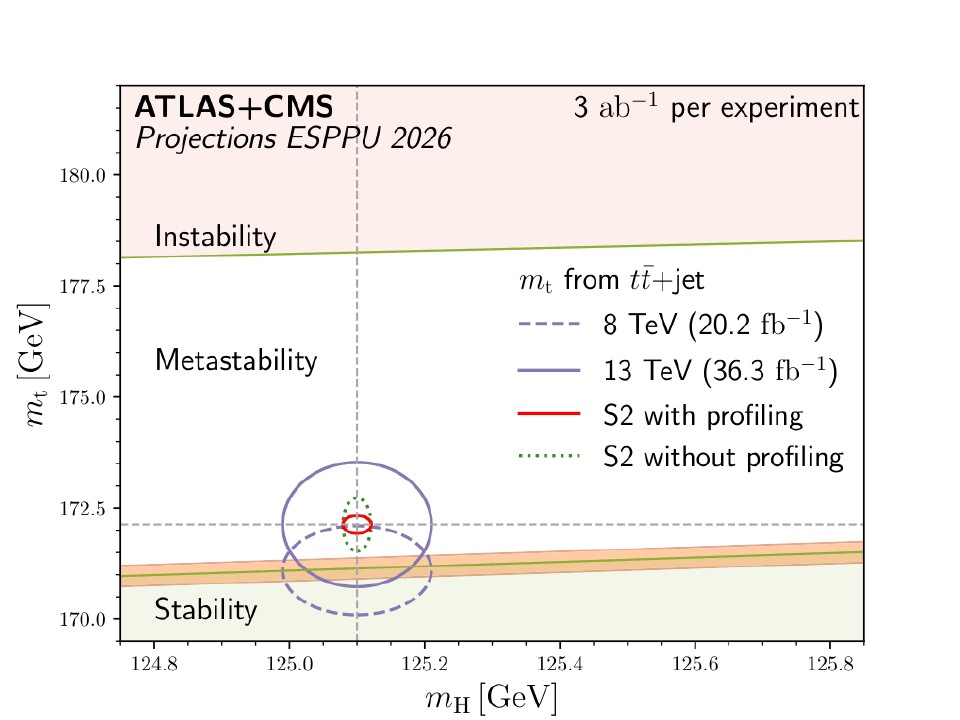}\end{minipage}
\caption{Left: projected CMS likelihood scan for the determination of the Higgs total width from the off--shell $ZZ$ production at the HL--LHC with 3 ab$^{-1}$~\cite{CepedaHLLHC}. Right: HL--LHC projections for the measurements of the Higgs boson and top quark masses in the plane $[m_t,M_H]$, with the regions of absolute stability and metastability of the electroweak vacuum; the band between them represents the uncertainty on $\alpha_s$~\cite{ATLAS:2025HLLHC}.}
\label{fig:HLLHC-width}
\vspace*{-5mm}
\end{figure}

As discussed in \S\ref{sec:1.3.2}, the total Higgs width can be constrained through the ratio of the off--shell and on--shell rates in $gg\to H^{(*)}\to ZZ\to4\ell$ and $2\ell2\nu$, assuming that the Higgs couplings are the same on and off shell. The present ATLAS and CMS measurements with the full Run~II data give $\Gamma_H$ values with uncertainties of about 2 MeV. At the HL--LHC, the CMS projection in the $4\ell$ channel gives $\Gamma_H=4.1^{+1.0}_{-1.1}$ MeV in S2, and the ATLAS projection $\Gamma_H=4.2^{+1.5}_{-2.1}$ MeV, with an expected combined precision of $4.1^{+0.7}_{-0.8}$ MeV~\cite{CepedaHLLHC}; the CMS likelihood scan is shown in the left panel of Fig.~\ref{fig:HLLHC-width}. The 2025 update confirms an uncertainty of about 0.7 MeV for the ATLAS+CMS combination~\cite{ATLAS:2025HLLHC}, i.e.\ a determination of the total width at the 20\% level, a factor of two to three better than the present one. Alternative methods, such as the shift of the $H\to\gamma\gamma$ mass peak due to the interference between the signal and the continuum background, which is proportional to the width, are expected to give weaker constraints, $\Gamma_H\lsim200$ MeV~\cite{CepedaHLLHC}. Finally, in a global fit of all Higgs channels assuming $\kappa_V\leq1$, the total width can be constrained to 5\% at 95\%CL~\cite{CepedaHLLHC}.

The Higgs boson mass, which is measured today with a precision of about 0.1\%, will be determined at the HL--LHC mainly from the $H\to ZZ^*\to4\ell$ channel, in which the improved momentum resolution of the upgraded trackers plays a key role: the projected uncertainties are 38 MeV for ATLAS and 26 MeV for CMS, leading to a combined uncertainty of $\Delta M_H = \pm 21$ MeV~\cite{ATLAS:2025HLLHC}. Together with the top quark mass, $M_H$ determines the stability of the electroweak vacuum discussed in chapter~1. The top quark mass will be measured with several techniques, whose precision is expected to be limited by the theoretical uncertainties: in the $t\bar t$+jet final state, the uncertainty is projected to be between 200 MeV, if the systematic uncertainties can be constrained with the large data sample and 600 MeV without such constraints, while the measurements with boosted top quarks are projected to reach 200--300 MeV for ATLAS and about 400 MeV for CMS~\cite{ATLAS:2025HLLHC}. The impact of these measurements on the stability of the electroweak vacuum is illustrated in the right panel of Fig.~\ref{fig:HLLHC-width}, which shows the HL--LHC projections in the $[m_t,M_H]$ plane together with the regions of absolute stability and metastability, the band between them reflecting the uncertainty on $\alpha_s$~\cite{ATLAS:2025HLLHC}. Note that the top--quark Yukawa coupling will also be constrained through four--top production, which is sensitive to it off--shell~\cite{ATLAS:2025HLLHC}.

\underline{The Higgs spin and CP properties}. 

\begin{figure}[!h]
\centerline{\hspace{-1.5cm} 
\begin{minipage}[c]{0.6\textwidth}\centering\includegraphics[width=\textwidth]{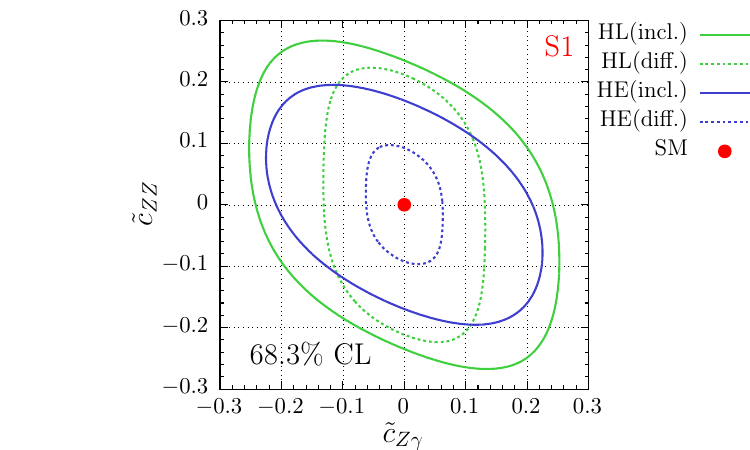}\end{minipage}~~~
\begin{minipage}[c]{0.48\textwidth}\centering\includegraphics[width=\textwidth]{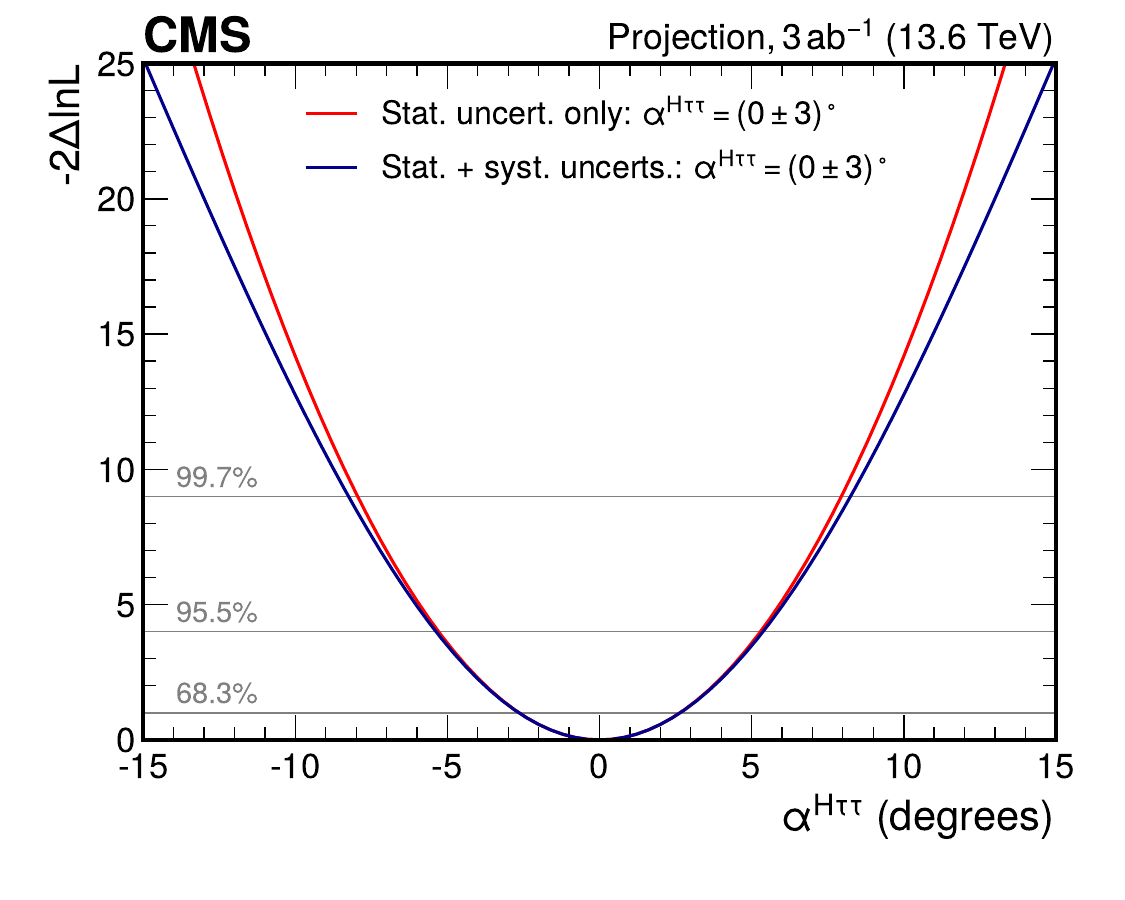}\end{minipage}
}
\caption{Left: expected 1$\sigma$ reach on the CP--violating parameters $\tilde c_{z\gamma}$ and $\tilde c_{zz}$ of the $HZ\gamma$ and $HZZ$ couplings from the $4\ell$ and $Z\gamma$ decays at the HL--LHC with 3 ab$^{-1}$ in the scenario S1 (the curves for the HE--LHC are also shown)~\cite{CepedaHLLHC}. Right: CMS projection for the determination of the CP--mixing angle of the $\tau$ Yukawa coupling at the HL--LHC~\cite{CMS_PAS_H}.}
\label{fig:HLLHC-CP}
\end{figure}

The spin--parity of the observed Higgs boson has been established to be $J^{PC}=0^{++}$, as discussed in \S\ref{sec:1.3.3}, and the HL--LHC will focus on the search for small CP--violating admixtures in its couplings. For the couplings to gauge bosons, CP--odd contributions arise only from higher--dimensional operators and are thus expected to be suppressed; they will be probed through the angular distributions in $H\to ZZ^*\to4\ell$ decays, in VBF and $VH$ production and in $H\to Z\gamma$ decays, with a sensitivity to the effective fractions of CP--odd contributions at the sub--percent level in the $HZZ$ case. The constraints on the CP--violating parameters of the $HZZ$ and $HZ\gamma$ vertices expected from the $4\ell$ and $Z\gamma$ decays with 3 ab$^{-1}$ are shown in Fig.~\ref{fig:HLLHC-CP} (left)~\cite{CepedaHLLHC}.

The most sensitive probes of CP violation are the Yukawa couplings, in which a CP--odd component can arise at tree level, as discussed in chapter~1 and in the context of extended Higgs sectors. In the $H\to\tau^+\tau^-$ channel, the CP--mixing angle of the $\tau$ Yukawa coupling, measured today with an uncertainty of about $15^\circ$, can be determined at the HL--LHC from the angle between the $\tau$ decay planes. The 2019 report estimated a sensitivity between $4$--$5^\circ$ in optimistic scenarios and an order of magnitude more in conservative ones~\cite{CepedaHLLHC}; the more recent CMS projection based on its full Run~II and Run~III analyses is shown in Fig.~\ref{fig:HLLHC-CP} (right). For the top quark Yukawa coupling, the CP structure will be probed in $t\bar tH$ and $tH$ production with $H\to\gamma\gamma$ and $b\bar b$, the single top channel being particularly sensitive to the relative sign of the top and $W$ couplings, as studied in detail in the 2019 report~\cite{CepedaHLLHC}; with 3 ab$^{-1}$, the precision on the CP--mixing angle of the top Yukawa coupling is expected to improve substantially compared to the present $\pm 50$--$70^\circ$ ranges.

\underline{The Higgs boson self--couplings}. 

The measurement of the trilinear coupling in Higgs pair production, discussed in \S\ref{sec:1.3.4}, is the main target of the HL--LHC for the reconstruction of the Higgs potential. The 2019 report projected a significance of about $3\sigma$ per experiment and $4\sigma$ for the ATLAS+CMS combination, with $0.5<\kappa_\lambda<1.5$ at 68\%CL and a secondary minimum in the likelihood that could be excluded at 99.4\%CL~\cite{CepedaHLLHC}. Thanks to the major improvements in the analysis techniques, in particular the graph--based deep--learning algorithms for $b$--jet and $\tau$ identification at low and high transverse momenta, the  projections are much more favorable~\cite{ATLAS:2025HLLHC}. In the combination of the $b\bar b\tau^+\tau^-$, $b\bar b\gamma\gamma$, resolved and boosted $b\bar bb\bar b$, multilepton and $b\bar b\ell^+\ell^-$ channels, the expected significance of $HH$ production is $6.0\sigma$ with 2 ab$^{-1}$ and $7.2\sigma$ with 3 ab$^{-1}$ in S2, and $7.6\sigma$ in S3, so that the observation of the process is expected for the combination of the two experiments and is possibly within reach of each of them.

\begin{figure}[!h]
\centerline{
\begin{minipage}[c]{0.53\textwidth}\centering\includegraphics[width=\textwidth]{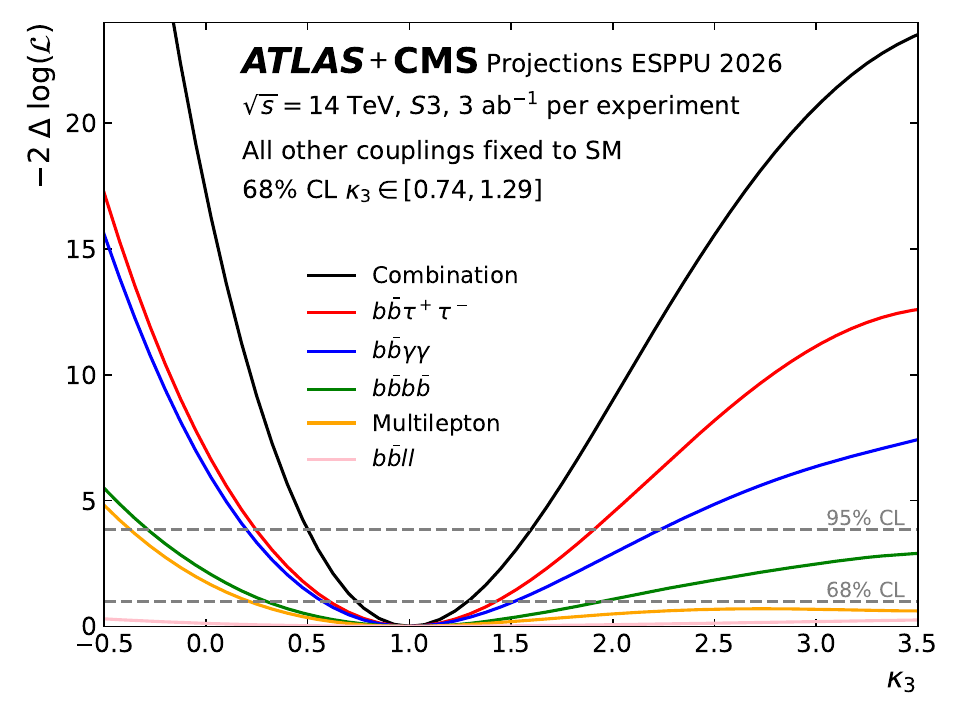}\end{minipage}~
\begin{minipage}[c]{0.49\textwidth}\centering\includegraphics[width=\textwidth,trim=3mm 8mm 17mm 18mm,clip]{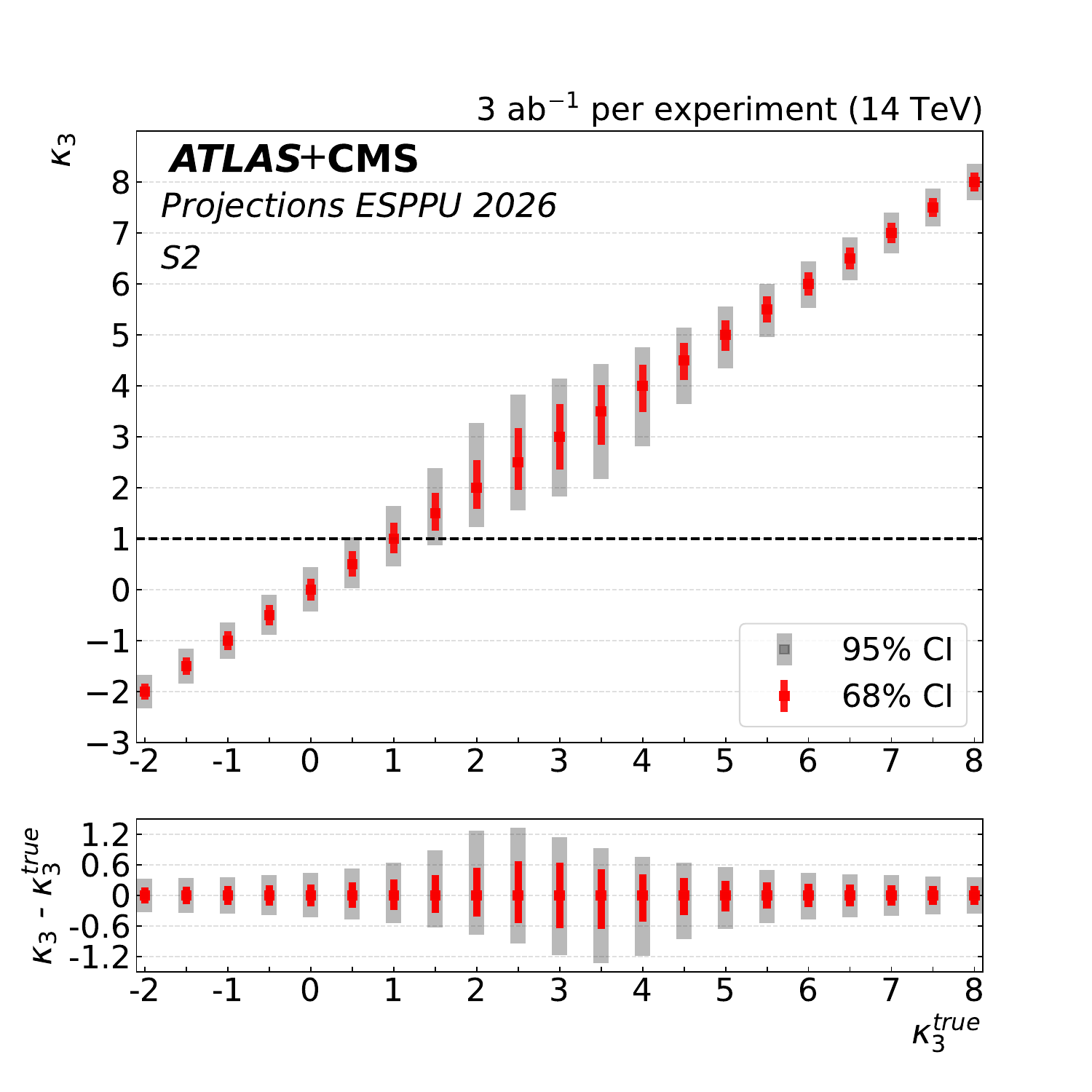}\end{minipage}
}
\vspace*{-1mm}
\caption{Left: expected ATLAS+CMS likelihood scans as a function of $\kappa_\lambda$ for the individual $HH$ decay channels and their combination with 3 ab$^{-1}$ in the scenario S3, assuming $\kappa_\lambda=1$. Right: the projected 68\% and 95\%CL intervals on $\kappa_\lambda$ as a function of its true value, with 3 ab$^{-1}$ in the scenario S2~\cite{ATLAS:2025HLLHC}.}
\label{fig:HLLHC-HH}
\vspace*{-5mm}
\end{figure}

The corresponding precision on the trilinear coupling is $^{+37}_{-32}\%$, $^{+31}_{-27}\%$ and $^{+29}_{-26}\%$, respectively; the likelihood scans for the individual channels and their combination are shown in Fig.~\ref{fig:HLLHC-HH} (left), the $b\bar b\tau^+\tau^-$ and $b\bar b\gamma\gamma$ channels being the most sensitive ones.  Because of the destructive interference between the box and triangle diagrams, the $HH$ cross section is minimal for $\kappa_\lambda\approx2.5$, but the SM value can nevertheless be excluded at 95\%CL if the true value is $\kappa_\lambda\gsim 1.7$ or $\kappa_\lambda\lsim0.5$, as illustrated in Fig.~\ref{fig:HLLHC-HH} (right). Compared with the present constraints of \S\ref{sec:1.3.4}, the HL--LHC will thus improve the determination of the trilinear coupling by a factor of about five and, together with the indirect constraints from single Higgs production, provide the first meaningful test of the shape of the Higgs potential.

The quartic Higgs self--coupling  $\lambda_4$ can only be accessed directly in triple Higgs production. Based on the ATLAS search for $HHH$ production in the $6b$ final state with the Run~II data, the expected limit at the HL--LHC is 86 times the SM cross section in the scenario S3, and the corresponding constraints in the $[\kappa_3,\kappa_4]$ plane will start to probe the region allowed by perturbative unitarity~\cite{ATLAS:2025HLLHC}.


\subsubsection{Beyond the SM physics}
\label{sec:HLLHC-BSM}

~~~~\underline{Heavy Higgs bosons of SM Higgs extensions}. 

The searches for the heavy neutral Higgs bosons of the MSSM and of 2HDMs discussed in chapters~2 and 3 will be considerably extended at the HL--LHC. The most sensitive channel at intermediate and high $\tb$ values is $H/A\to\tau^+\tau^-$, with the Higgs bosons produced in gluon fusion and in association with $b$ quarks. The ATLAS and CMS analyses of the Run~II data have been extrapolated to 3 ab$^{-1}$, taking into account the improved detector performance and the reduced systematic uncertainties~\cite{CepedaHLLHC}. In the hMSSM, the ATLAS projection shows that the region $\tb>1$ could be excluded at 95\%CL for $250~{\rm GeV}<M_A<350$ GeV, and $\tb>10$ for $M_A=1.5$ TeV, while the region with a $5\sigma$ discovery potential extends significantly below the present exclusion limits; for $M_A$ above the $t\bar t$ threshold, the decays $A/H\to t\bar t$ reduce the sensitivity of the $\tau\tau$ search at low $\tb$, which must be complemented by the searches in the $t\bar t$ channel and, below this threshold, in the $A\to Zh$ and $H\to hh$ channels~\cite{CepedaHLLHC}. These projections are probably conservative, as the first search with Run~III data already approaches the sensitivity expected with the full Run~II+III data~\cite{ATLAS:2026tautau}.

\begin{figure}[!h]
\centering
\begin{minipage}[c]{0.40\textwidth}\centering\includegraphics[width=\textwidth]{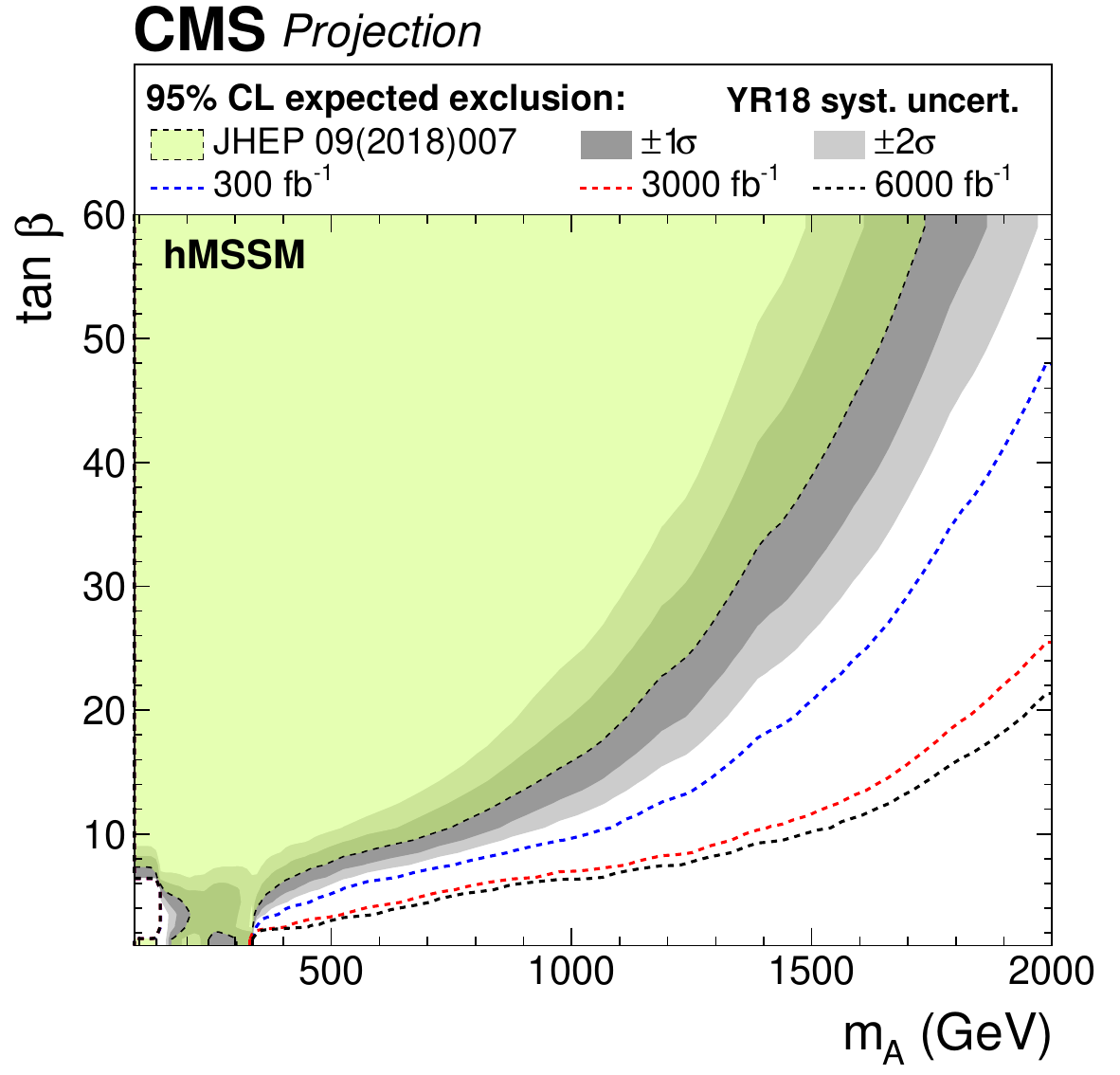}\end{minipage}\hfill
\begin{minipage}[c]{0.57\textwidth}\centering\includegraphics[width=\textwidth]{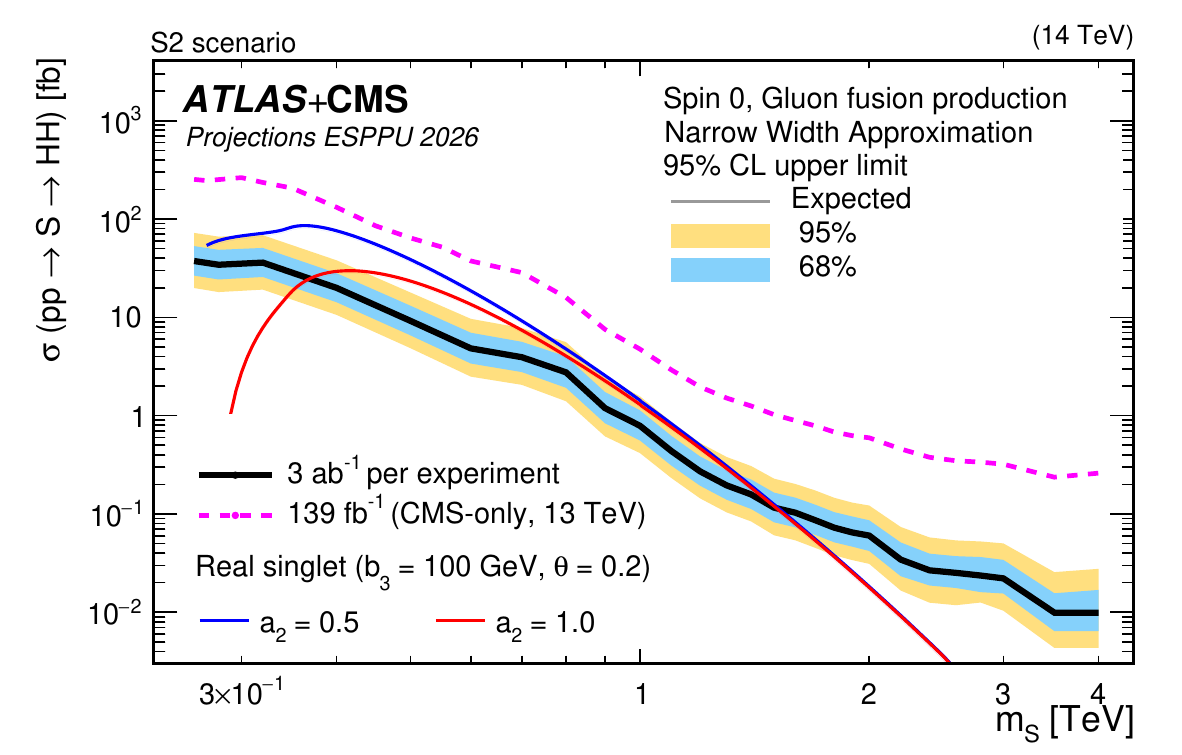}\end{minipage}
\caption{Left: projected 95\%CL exclusion region in the hMSSM $[M_A,\tb]$ plane from the CMS searches for $H/A\to\tau^+\tau^-$ at the HL--LHC with 3 ab$^{-1}$~\cite{CepedaHLLHC}. Right: expected 95\%CL upper limit on $\sigma(gg\to S\to hh)$ as a function of the scalar mass with 3 ab$^{-1}$ per experiment in the scenario S2, compared with the present CMS limit with 139 fb$^{-1}$ and with the expected cross sections in a heavy real singlet model for two values of the coupling~\cite{ATLAS:2025HLLHC}.}
\label{fig:HLLHC-hMSSM}
\end{figure}

The projected exclusion region in the hMSSM $[M_A,\tb]$ plane obtained by CMS is shown in the left panel of Fig.~\ref{fig:HLLHC-hMSSM}, the result of ATLAS being very similar. Combined with the constraints from the measurements of the couplings of the observed Higgs boson discussed above, which probe the region of low $M_A$ for all $\tb$ values, the HL--LHC will thus probe a large part of the hMSSM parameter space for masses up to the TeV scale. The charged Higgs bosons will be searched for in the $H^\pm\to\tau\nu$ and $tb$ channels, and the additional channels discussed in chapter~3, such as $A\to ZH$ and $H\to hh$, will probe the 2HDM parameter space away from the alignment limit~\cite{CepedaHLLHC}. 

More generally, a heavy scalar $S$, such as the heavy CP--even state of a 2HDM or a singlet--like state mixing with the Higgs boson, can be searched for in the $S\to hh$, $S\to ZZ$ and $t\bar tS\to t\bar tt\bar t$ channels, which complement the precision Higgs measurements~\cite{ATLAS:2025HLLHC}. The right panel of Fig.~\ref{fig:HLLHC-hMSSM} shows the expected 95\%CL upper limit on $\sigma(gg\to S\to hh)$ as a function of the scalar mass, in the narrow width approximation, with 3 ab$^{-1}$ per experiment in the scenario S2; it combines the $b\bar b\tau^+\tau^-$, $b\bar b\gamma\gamma$ and boosted $b\bar bb\bar b$ final states, other channels being expected to contribute up to masses of about 1 TeV. The limit, of the order of 10 fb for $M_S\approx500$ GeV and decreasing to about 0.1 fb at a few TeV, improves by about an order of magnitude on the present CMS limit with 139 fb$^{-1}$, also shown, and is compared with the cross section predicted in a model with a heavy real singlet scalar for two values of the scalar portal coupling, showing that a large part of its parameter space can be probed~\cite{ATLAS:2025HLLHC}.

\underline{Invisible and exotic decays of the 125 GeV Higgs boson}. 

Invisible Higgs decays will be searched for directly in all production channels, the VBF channel being the most sensitive, and indirectly through the global fit of the Higgs signal strengths. The CMS projection for the VBF search with 3 ab$^{-1}$, for an invariant mass of the two tagging jets $M_{jj}>2.5$ TeV and a missing transverse energy threshold of about 200 GeV, reaches a sensitivity of about 4\% on ${\rm BR}(H\to{\rm inv})$~\cite{CMS-PAS-FTR-18-016}; assuming a similar performance for ATLAS, a combined limit ${\rm BR}(H\to{\rm inv})\lsim3\%$ can be set. Including the other production channels, the combination of ATLAS and CMS is expected to give ${\rm BR}(H\to{\rm inv})<2.5\%$ at 95\%CL~\cite{CepedaHLLHC}, a projection that remains valid according to the 2025 update~\cite{ATLAS:2025HLLHC}. This is a factor of about four better than the present limit of about 10\%. 

\begin{figure}[!h]
\centering
\begin{minipage}[c]{0.48\textwidth}\centering\includegraphics[width=\textwidth]{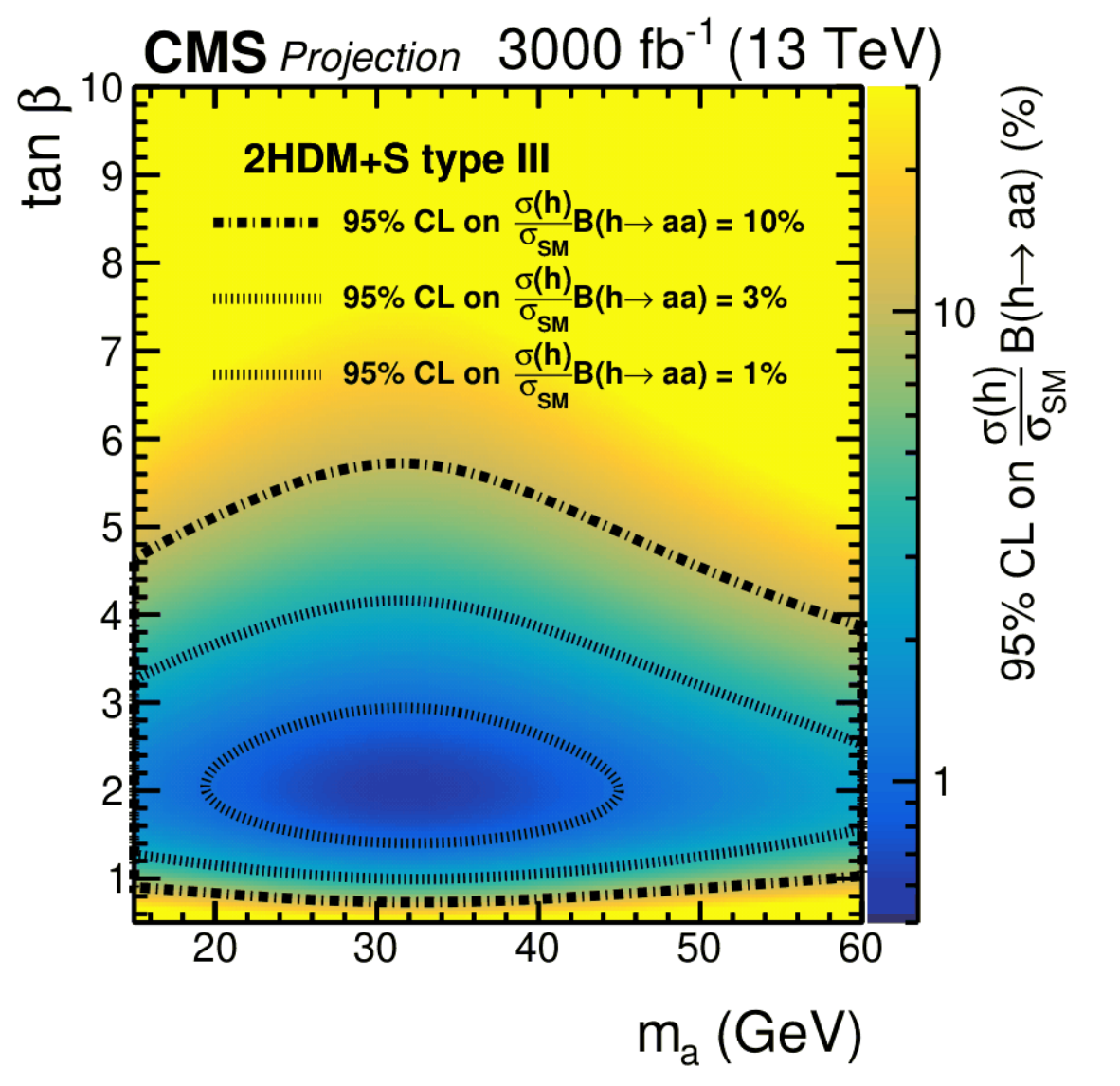}\end{minipage}\hfill
\begin{minipage}[c]{0.48\textwidth}\centering\includegraphics[width=\textwidth]{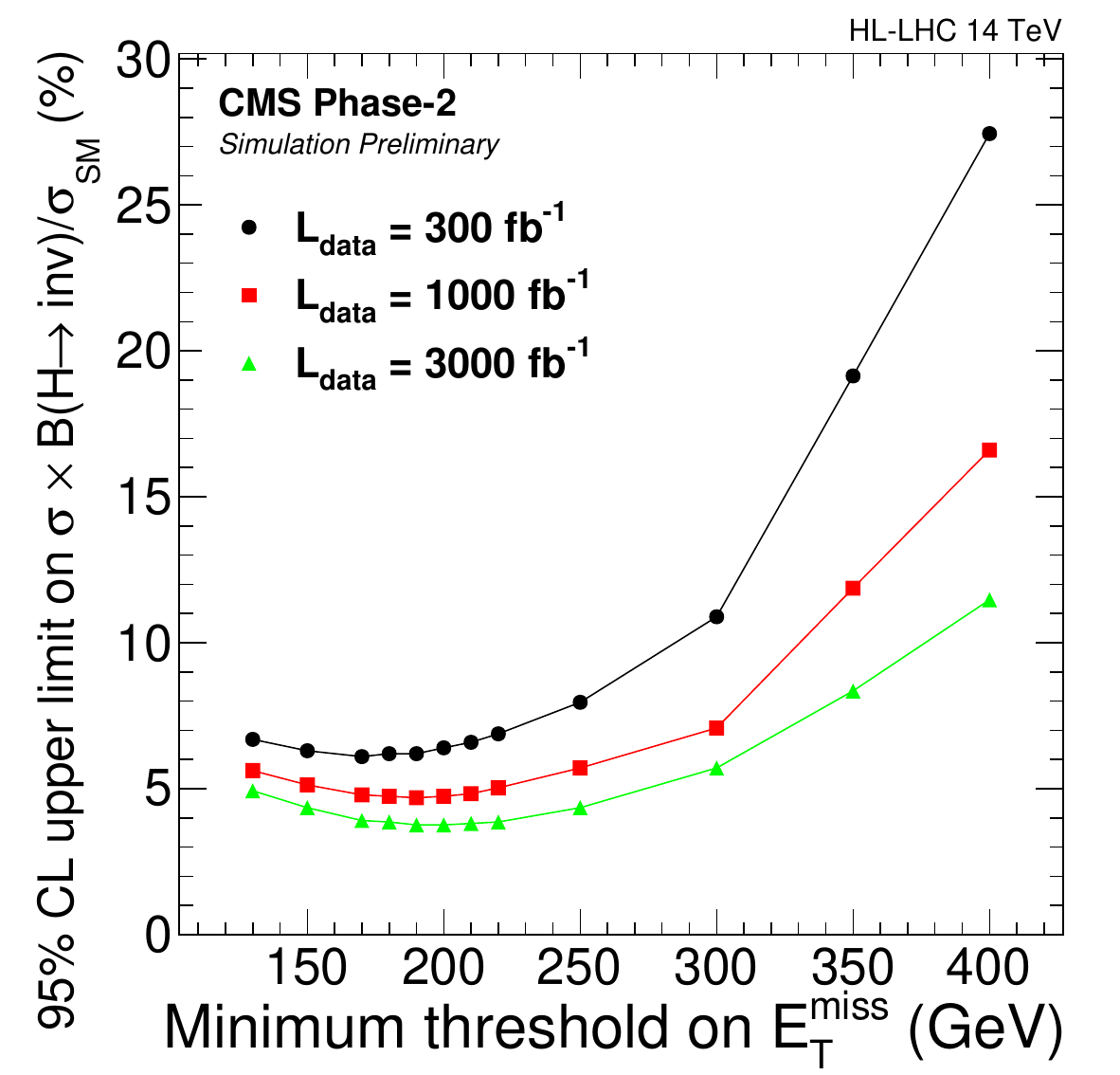}\end{minipage}
\caption{Left: expected 95\%CL upper limits on $(\sigma(H)/\sigma_{\rm SM})\,{\rm BR}(H\to aa)$ (color scale and contours at 10\%, 3\% and 1\%) from the CMS $H\to aa\to 2b2\tau$ search with 3 ab$^{-1}$, in the $[m_a,\tb]$ plane of the type III (lepton--specific) 2HDM plus singlet model. Right: 95\%CL limits on ${\rm BR}(H\to{\rm inv})$ from the CMS VBF search as a function of the missing transverse energy threshold, for different integrated luminosities~\cite{CepedaHLLHC}.}
\label{Fig:HL-LHC-inv}
\end{figure}

The right panel of Fig.~\ref{Fig:HL-LHC-inv} shows the 95\%CL limit on ${\rm BR}(H\to{\rm inv})$ from the CMS VBF search as a function of the threshold on the missing transverse energy, for different integrated luminosities: the sensitivity improves from about 6\% with 300 fb$^{-1}$ to about 4\% with 3 ab$^{-1}$, the best limits being obtained for thresholds between about 150 and 220 GeV~\cite{CepedaHLLHC}. The indirect constraint from the signal strengths depends on the assumptions on the Higgs couplings and could be tighter or looser than the direct one, depending on whether a universal coupling modifier is smaller or larger than unity.

In the minimal Higgs portal scenario, in which a scalar, fermion or vector particle lighter than $\frac12M_H$ couples only to the Higgs boson, the limit ${\rm BR}(H\to{\rm inv})<2.5\%$ translates into an upper bound on the portal coupling which is about a factor of two stronger than the present one, the invisible width being proportional to the square of this coupling; in models with a scalar singlet mixing with the Higgs boson, the constraints from the invisible decays combine with those on the mixing angle from the Higgs signal strengths~\cite{CepedaHLLHC}.

The large number of Higgs bosons will also allow sensitive searches for exotic decays into pairs of light scalars or pseudoscalars, $H\to aa$, predicted for instance in the 2HDM plus singlet models and in the NMSSM discussed in chapters~2 and 3~\cite{CepedaHLLHC}. The CMS projections of the searches in the $2b2\tau$ and $2\mu2\tau$ final states show that branching ratios ${\rm BR}(H\to aa)$ at the percent level can be probed for $M_a$ between about 15 and 60 GeV in the various types of 2HDM plus singlet models~\cite{CepedaHLLHC}. 

As an example, the left panel of Fig.~\ref{Fig:HL-LHC-inv} shows the expected 95\%CL upper limit on $(\sigma(H)/\sigma_{\rm SM})\,{\rm BR}(H\to aa)$ from the $2b2\tau$ search with 3 ab$^{-1}$ in the $[m_a,\tb]$ plane of the 2HDM plus singlet model of type III, i.e.\ with lepton--specific Yukawa couplings, with contours at 10\%, 3\% and 1\%: the best sensitivity, below 1\%, is reached for $\tb\approx2$ and $M_a\approx20$--45 GeV, where the $a\to b\bar b$ and $a\to\tau^+\tau^-$ decays have comparable rates; and the $4\tau$ final state, which dominates for $M_a$ between the $\tau$ pair and $b$ pair thresholds in many models, extends this sensitivity to lighter states. The $2b2\mu$ channel, in which the backgrounds are small, is particularly promising: a sensitivity to ${\rm BR}(H\to aa\to2b2\mu)$ of a few times $10^{-5}$ is expected with 3 ab$^{-1}$ for $15~{\rm GeV}\leq M_a\leq60$ GeV~\cite{CepedaHLLHC}. These searches will thus probe a large part of the parameter space of the models with light (pseudo)scalars which are not accessible otherwise.

\underline{A tentative summary of the discussion}. 

With 3 ab$^{-1}$ per experiment, the HL--LHC will turn
the Higgs boson into a precision object. The couplings to the gauge bosons, the
third--generation fermions, the gluons and the photons will be measured with a
precision of 1.5--4\%, those to muons and to $Z\gamma$ at the level of 3\% and 7\%,
while the charm Yukawa coupling will start to be constrained, $|\kappa_c|<1.5$.
The total width will be determined at the 20\% level from off--shell production,
invisible decays will be probed down to a branching ratio of 2.5\%, and the Higgs
and top quark masses will be measured with uncertainties of about 20 MeV and
500 MeV, respectively. Most importantly, Higgs pair production should be
observed, with an expected significance above $7\sigma$, giving access to the
trilinear self--coupling with a precision of about 30\% and to the $HHVV$ coupling
at the 15\% level, a first direct test of the shape of the Higgs potential. 
In parallel, the searches for additional Higgs bosons, for exotic decays of the
125 GeV state and for the many other signatures listed above will probe a large
part of the parameter space of the extended Higgs sectors discussed in chapters~2 and 3. At the HL-LHC, many other searches related to the Higgs sector can be performed and some have been studied in detail in the 2019 report~\cite{CepedaHLLHC}. A short list includes:

-- exotic Higgs decays into long--lived particles which require dedicated triggers;

-- exotic Higgs decays into dark photons, $h\to Z_D Z_D$ and $ZZ_D$ and into axion--like particles $a$ such as $h\to Za$ and $h\to aa$ with $a\to\gamma\gamma$ for instance;
-- additional Higgs bosons lighter than 125 GeV which could be observed in particular in the $\gamma\gamma$ and $\tau\tau$ channels (relevant for the excesses discussed previously);

-- lepton--flavor violating decays $h\to e\tau$, $\mu\tau, e\mu$, which probe off--diagonal Yukawas;

\-- heavy Higgs bosons in bosonic final states, $H\to ZZ$ and $WW$, the ``Higgs--to--Higgs'' decays $A\to ZH$ and $H\to hh$ of 2HDMs, and the interference effects between heavy Higgs signals and the QCD backgrounds, in particular in the $t\bar t$ channel;

-- heavy Higgs bosons giving $t\bar thh$ final states (as it occurs in composite Higgs models).

These dedicated searches, together with the precision measurements in the Higgs sector and elsewhere\footnote{
Electroweak precision measurements are the natural complement to the Higgs boson measurements discussed here. 
The $W$ boson mass and the effective weak mixing angle in the electroweak sector, and the top quark mass and the strong coupling constant in the strong sector, will be measured with a better precision, providing more stringent tests of the SM at the quantum level than presently.}, will make the HL--LHC the main tool for the exploration of the electroweak symmetry breaking sector during the next two decades, and its legacy measurements will remain relevant during the operation of the next collider~\cite{ATLAS:2025HLLHC}.


\subsection{The FCC-ee and other lepton colliders}
\label{sec:FCCee}

Lepton colliders were proposed as the natural complement of the LHC long before the Higgs discovery, and the physics of the Higgs boson at these machines has been studied in great detail, in particular for the linear colliders TESLA, ILC and CLIC~\cite{AguilarSaavedra:2001rg,Djouadi:2007ik,ILC:2013jhg,Battaglia:2004mw,Linssen:2012hp,Moortgat-Picka:2015yla} and, more recently, for the circular machines FCC--ee and CEPC~\cite{Gomez-Ceballos:2013zzn,FCC:2018byv,CEPC-SPPCStudyGroup:2015csa,CEPCStudyGroup:2018ghi,FCCFSR}; see also the reviews of Tome~I and Tome~II~\cite{Tome1,Tome2}. The clean environment, the absence of an underlying event and of pile--up, the known initial state and the democratic production of all final states allow for measurements that are impossible or extremely difficult at hadron colliders: the model--independent determination of the Higgs couplings and total width, the detection of invisible and ``untagged'' decays, and the study of decays into light quarks and gluons. The machine that has been chosen in the 2026 update of the European Strategy~\cite{ESG:2025strategy}, the FCC--ee, will run at several energies, as summarized in Table~\ref{tab:FCCee-runs}: at the $Z$ pole with $6\times 10^{12}$ $Z$ bosons (Tera--$Z$), at the $WW$ threshold, at the maximum of the $ZH$ cross section around $\sqrt s=240$ GeV with more than two million Higgs bosons, and around and above the $t\bar t$ threshold, up to $\sqrt s=365$ GeV~\cite{FCCFSR,FCC:manifesto}. The CEPC in China has a very similar program. The linear colliders, the LCF at CERN or the ILC in Japan and CLIC, start at 250 or 380 GeV and can be extended to energies of 0.5--1 TeV and up to 3 TeV, with polarized beams and the possibility of a $\gamma\gamma$ option~\cite{LCVision,LCF:2025}. At still higher energies, a muon collider is the most promising option~\cite{MuonCollider}.

\begin{table}[!h]
\centering
\renewcommand{\arraystretch}{1.25}
{\small
\begin{tabular}{|l|c|c|c|c|c|}\hline
working point & $Z$ pole & $WW$ threshold & $ZH$ & \multicolumn{2}{c|}{$t\bar t$} \\ \hline
$\sqrt s$ [GeV] & 88, 91, 94 & 157, 163 & 240 & 340--350 & 365 \\
run time [years] & 4 & 2 & 3 & 1 & 4 \\
$\int {\cal L}$ [ab$^{-1}$] & 205 & 19.2 & 10.8 & 0.42 & 2.70 \\
events & $6\times10^{12}$ $Z$ & $2.4\times 10^8$ $WW$ & $2.2\times10^6$ $ZH$ & \multicolumn{2}{c|}{$2\times10^6$ $t\bar t$, $3.7\times10^5$ $ZH$} \\
 & & & $6.5\times10^4$ $WW\!\to\! H$ & \multicolumn{2}{c|}{$9.2\times10^4$ $WW,ZZ\!\to\! H$} \\ \hline
\end{tabular}}
\caption{The baseline FCC--ee operation model with four interaction points, with the center--of--mass energies, the duration of the runs, the integrated luminosities summed over the four experiments and the numbers of events~\cite{FCCFSR,FCC:manifesto}.}
\label{tab:FCCee-runs}
\vspace*{-3mm}
\end{table}

\subsubsection{Higgs production and signals at lepton colliders}
\label{sec:ee-prod}

In $e^+e^-$ collisions, the main mechanisms for the production of the SM Higgs boson are the following~\cite{Tome1,Tome2,Djouadi:2007ik}
\bea
{\rm Higgs\!-\!strahlung}: & & e^+ e^- \rightarrow Z^* \rightarrow Z {H} , \nonumber \\
WW \ {\rm fusion}: & & e^+ e^- \rightarrow \bar{\nu}\nu \, W^*W^* \rightarrow \bar{\nu} \nu \, {H} , \nonumber \\ 
ZZ \ {\rm fusion}: & & e^+ e^- \rightarrow e^+ e^- Z^*Z^* \rightarrow e^+ e^- {H} , \nonumber \\ 
{\rm radiation \ off \ heavy\ fermions}: & & e^+ e^- \rightarrow \gamma^*,Z^* \rightarrow f \bar{f} {H} , \nonumber \\
{\rm double \ Higgs \ production}: & & e^+ e^- \rightarrow Z{H}{H}, \ \bar\nu \nu {H}{H}. 
\label{eq:ee-processes}
\eea
Let us discuss these processes channel by channel. 

\underline{Higgs--strahlung.} The cross section for the Higgs--strahlung process reads~\cite{Tome1,Barger:1993wt}
\beq 
\sigma(e^+e^- \to ZH) = \frac{G_F^2 M_Z^4}{96 \pi s} (\hat{v}_e^2+\hat{a}_e^2) \ \lambda^{1/2} \frac{ \lambda+ 12M_Z^2/s}{(1-M_Z^2/s)^2} \, , 
\label{eq:ZH}
\eeq
where $\hat{a}_e=-1$ and $\hat{v}_e=-1+4s_W^2$ are the $Z$ charges of the electron and $\lambda=(1-M_{H}^2/s-M_Z^2/s)^2-4M_{H}^2M_Z^2/s^2$ is the usual two--body phase--space function. The cross section scales as $1/s$ at high energies and, for $M_{H}=125$ GeV, is maximal at $\sqrt{s}\approx M_Z+\sqrt{2}M_{H} \approx 240$ GeV, where it amounts to about 200 fb including initial state radiation. The recoiling $Z$ boson is mono--energetic, $E_Z = (s-M_{H}^2+M_Z^2)/(2\sqrt{s})$, and the Higgs mass can be derived from the energy of the $Z$ boson, $M_{H}^2 =s -2\sqrt{s} E_Z +M_Z^2$, if the beam energies are precisely known; this is the basis of the recoil mass technique that allows one to select the Higgs boson independently of its decays, which is essential when the Higgs decays invisibly. The angular distribution, ${\rm d}\sigma/{\rm d}\cos\theta \propto \lambda \sin^2\theta +8M_Z^2/s$, approaches the $\sin^2\theta$ form typical of the production of a spin--zero particle at high energies where the $Z$ boson is longitudinally polarized.

\underline{Vector boson fusion.} The $WW$ fusion channel, similar to VBF at hadron colliders, is most important for small values of the ratio $M_{\cal H}/\sqrt{s}$, i.e.\ at high energies where the cross section grows like $M_V^{-2}\log(s/M_{\cal H}^2)$. It can be written as~\cite{Kilian:1995tr}
\bea 
\sigma (e^+e^- \! \to \! \nu\bar\nu {H}) \!= \! \frac{G_F^3 M_V^4}{64 \sqrt{2} \pi^3} \int_{\kappa_{H}}^1 {\rm d}x \int_x^1 \frac{ {\rm d}y}{[1\! +\! (y\!- \!x)/ \kappa_V]^2} \left[ (\hat{v}_e^2\! +\! \hat{a}_e ^2)^2 f(x,y) \! + \! 4 \hat{v}_e^2 \hat{a}_e^2 g(x,y) \right].  
\label{WWxsection} 
\eea 
\vspace*{-4mm}
\bea 
f(x,y) &=& \left(\frac{2x}{y^3} -\frac{1+2x}{y^2} +\frac{2+x}{2y}
-\frac{1}{2} \right)\left[ \frac{z}{1+z} -\log (1+z) \right]
+\frac{x}{y^3}\frac{z^2(1-y)} {1+z} \, , \nonumber \\ 
g(x,y) &=& \left(-\frac{x}{y^2} +\frac{2+x}{2y} -\frac{1}{2} \right) 
\left[ \frac{z}{1+z} -\log (1+z) \right] ,
\eea
with $\kappa_{H} =M_{H}^2/s$, $\kappa_V=M_V^2/s$, $z=y(x-\kappa_{H})/(\kappa_Vx)$, and $\hat{v}_e=\hat a_e=\sqrt2$ for $W$ bosons; the same expression holds for $ZZ$ fusion with the $Z$ charges and $V=Z$. For $M_{H}= 125$ GeV, the $WW$ fusion cross section is comparable to that of Higgs--strahlung at $\sqrt s \approx 450$ GeV and dominates at higher energies, while the $ZZ$ fusion cross section is an order of magnitude smaller, a consequence of the smaller neutral current couplings; it has, however, the advantage of a fully reconstructed final state that allows for a recoil mass analysis.

\underline{Associated production with heavy fermions.} The $f\bar f{\cal H}$ final state is generated almost exclusively by Higgs radiation off the fermion lines, the emission off the $Z$ line being small. Neglecting this contribution and the mass effects, the Dalitz plot density reads~\cite{Djouadi:1991tka,Djouadi:1992gp}
\bea
\frac{d \sigma}{ dx_1 dx_2}(e^+e^- \! \to \! f\bar f {H}) =
\frac{\bar{\alpha }^2 g_{{H}ff}^2 m_f^2 N_c^f}{12 \pi s\, v^2} \hspace*{-4mm} & & \left\{ \left[ e_e^2 e_f^2 + \frac{2 e_e e_f {v}_e {v}_f}{1-z}+\frac{( {v}_e^2
 + {a}_e^2) ({v}_f^2 + {a}_f^2)}{(1- z)^2} \right] \right. \nonumber
\\ && \hspace*{-1.8cm}\times \frac{ x_{H}^2}{(1-x_1)(1-x_2)} - \left. 2 \frac{{v}_e^2+ {a}_e^2}{(1- z)^2} {a}_f^2 (1+x_{H}) \right\} \, , 
\label{ttHxsection}
\eea
where $x_{1,2}=2 E_{f,\bar f}/\sqrt{s}$ and $x_{H}=2-x_1-x_2$ are the reduced energies of the final state particles, $z=M_Z^2/s$ and $v_f,a_f$ the $Z$ charges normalized as in Tome~I. This expression approximates the total cross section at the 10\% level; for the top quark, the full mass dependence is needed, the phase space boundary being given by
\begin{equation}
\left| \frac{2(1-x_1-x_2+2\mu_f-\mu_{H}) + x_1x_2}
{\sqrt{x_1^2-4\mu_f} \sqrt{x_2^2-4\mu_f}} \right| \leq 1 \, , \quad \mu_i=m_i^2/s \, .
\label{eq:dalitzbound}
\end{equation}
The $e^+e^-\to t\bar t{H}$ process gives a direct access to the top Yukawa coupling; with a threshold at $\sqrt s\approx 470$ GeV, it requires energies of 550 GeV or more to have a useful rate, as will be discussed in \S\ref{sec:ee-LC}. The same formula, with the appropriate CP--odd couplings, describes the radiation of a pseudoscalar $A$ boson off heavy fermions, which will be discussed in the context of the Tera--$Z$ run.

\underline{Higgs pair production.} In the SM, the Higgs boson can be pair produced\footnote{
In 2HDMs like the MSSM, the pair production of a CP--even ${\cal H}=h,H$ and the CP--odd $A$ bosons occurs at the tree level, with a cross section given by~\cite{Tome2}, 

\centerline{ $\sigma( e^+e^- \to {\cal H} A) = g_{ {\cal H} AZ}^2 \sigma_{ \rm SM}( e^+ e^- \to {\cal H} Z) \times {\lambda_{A {\cal H} }^{3/2} }/{ \big[\lambda_{Z {\cal H} }^{1/2} (\lambda_{Z  {\cal H}} + 12M_Z^2/ s)} \big]$}

\noindent where $g_{hAZ}\!=\!\cos(\beta\!-\!\alpha)$ and $g_{HAZ}\!=\!\sin(\beta\!-\!\alpha)$, so that in the alignment or decoupling limits the process is relevant only for the heavy $H$. Charged Higgs bosons are pair produced in $e^+e^- \! \to\! H^+H^-$ through $s$--channel photon and $Z$ exchange, with a rate that depends only on $M_{H^\pm}$ and is not suppressed by mixing angles.} in the double Higgs--strahlung process $e^+e^- \to ZHH$ and in the fusion process $e^+e^- \to \nu\bar\nu HH$, through diagrams that involve the trilinear self--coupling $\lambda_{HHH}$ and diagrams in which the two Higgs bosons are emitted from the gauge boson lines~\cite{Djouadi:1999gv}. The cross sections are small, at most 0.2 fb for $ZHH$ around $\sqrt s=550$ GeV and of order 1 fb for $\nu\bar\nu HH$ at $\sqrt s=3$ TeV, and they will be discussed in \S\S\ref{sec:ee-365} and \ref{sec:ee-LC}.

\underline{The Higgs cross sections and signals.} 

\begin{figure}[!h]
\vspace*{-3.2cm}
\centerline{\hspace*{-2cm}
\includegraphics[scale=1.05]{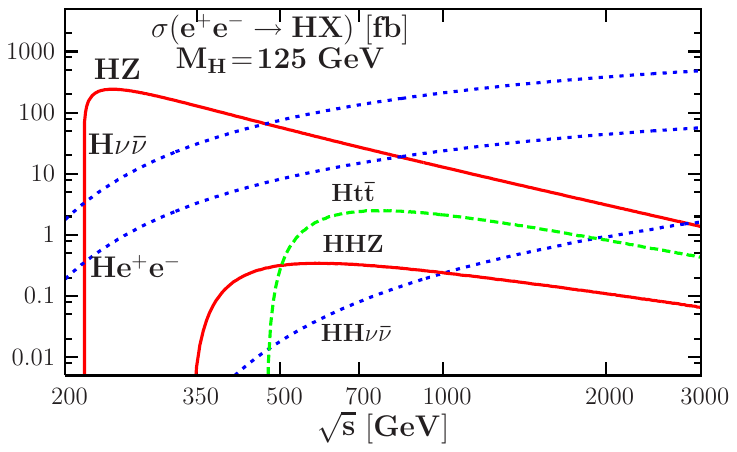}
}
\vspace*{-19.8cm}
\caption{The production cross sections of the SM Higgs boson in $e^+e^-$ collisions as a function of the center--of--mass energy in the dominant channels for $M_H=125$ GeV.}
\vspace*{-.1cm}
\label{Fig:BLHC3}
\end{figure}

The production cross sections in all the channels discussed before are shown in Fig.~\ref{Fig:BLHC3} for the SM Higgs boson with a mass $M_H=125$ GeV, as a function of the c.m.\ energy~\cite{Tome1,deBlas:2019rxi}. In extensions of the SM with two Higgs doublets, the CP--odd $A$ and the charged $H^\pm$ bosons, which have no tree--level couplings to gauge bosons, are produced in pairs, $e^+e^- \to {\cal H}A$ and $H^+H^-$, or in association with heavy fermions. The cross sections are obtained from the SM ones by including the reduced couplings $g_{{\cal H}VV}$ and $g_{{\cal H}ff}$ of the ${\cal H}$ state to gauge bosons and fermions, normalized to their SM values, with $g_{hVV}=\sin(\beta-\alpha)$ and $g_{HVV}=\cos(\beta-\alpha)$ in 2HDMs; see chapters~2 and 3.

Table \ref{tab:ee-Higgs-xs} displays the LO cross sections for the two most important channels, Higgs-strahlung and $WW$ fusion,  at selected and envisaged c.m. energies of the collider with and without initial beam $e^\pm$ polarizations.

\begin{table}[!h]
\vspace*{-.2cm}
\centering
\renewcommand{\arraystretch}{1.15}
\begin{tabular}{|c||c|c|c||c|c|c|}\hline
 & \multicolumn{3}{c||}{unpolarized beams} & \multicolumn{3}{c|}{$P_{e^-}=-0.8$, $P_{e^+}=+0.3$} \\ \hline
$\sqrt s$ [GeV] & $\sigma(ZH)$ & $\sigma(\nu_e\bar\nu_eH)$ & total & $\sigma(ZH)$ & $\sigma(\nu_e\bar\nu_eH)$ & total \\ \hline
240 & 202.5 & \phantom{0}5.6 & 208.1 & 284.4 & 13.1 & 297.5 \\
250 & 210.9 & \phantom{0}6.4 & 217.3 & 296.2 & 15.0 & 311.2 \\
350 & 132.8 & 25.6 & 158.4 & 186.5 & 59.9 & 246.4 \\
365 & 122.2 & 29.3 & 151.5 & 171.6 & 68.6 & 240.2 \\
380 & 112.7 & 33.3 & 146.0 & 158.3 & 77.9 & 236.2 \\ \hline
\end{tabular}
\caption{Cross sections (in fb) for Higgs--strahlung, $e^+e^-\to ZH$, and $WW$ fusion, $e^+e^-\to\nu_e\bar\nu_e H$, at several c.m.\ energies for $M_H=125$ GeV, at leading order including initial state radiation, for unpolarized beams and for the polarizations $P_{e^-}=-0.8$ and $P_{e^+}=+0.3$. 
The $ZZ$ fusion contribution, about 10\% of the $WW$ fusion one, is not included.}
\label{tab:ee-Higgs-xs}
\vspace*{-.5cm}
\end{table}

The signals of the SM--like Higgs boson are extremely clean~\cite{FCCFSR,LCVision}. In Higgs--strahlung, the $Z$ boson is reconstructed in its leptonic and hadronic decays and the Higgs boson either from its recoil, which provides the inclusive cross section and thus the $HZZ$ coupling, or from its decays: the $b\bar b$, $c\bar c$ and $gg$ final states are separated with the help of the excellent vertex detectors and the modern jet--flavor tagging algorithms, which also give some sensitivity to $H\to s\bar s$; the $\tau^+\tau^-$, $WW^*$, $ZZ^*$, $\gamma\gamma$, $Z\gamma$ and $\mu^+\mu^-$ channels are reconstructed as at hadron colliders, but with much smaller backgrounds; and invisible decays appear as a peak in the recoil mass spectrum with nothing else in the detector. In $WW$ fusion, the Higgs boson is produced with missing energy and its visible decays are reconstructed; the combination with the Higgs--strahlung channel gives access to the $HWW$ coupling. The main backgrounds, $e^+e^-\to WW,ZZ$ and $q\bar q$, are known with high precision and can be measured in the data.\vspace*{-2mm}

\subsubsection{The SM Higgs factory at 240 GeV in the HZ process}
\label{sec:ee-240}

At $\sqrt s\!=\!240$ GeV, FCC--ee will collect 11 ab$^{-1}$ of data in three years with four detectors, corresponding to $2.2\times 10^6$ $ZH$ events, to which $6.5\times 10^4$ events from $WW$ fusion are added~\cite{FCCFSR}; the CEPC plans a comparable sample, while the LCF would collect about 3 ab$^{-1}$ at 250 GeV with polarized beams~\cite{LCF:2025}. As for the LHC in \S\ref{sec:1.4}, we discuss the determination of the Higgs couplings, of the total and invisible widths and of the CP properties.

\underline{The Higgs couplings}.

The key measurement is that of the inclusive $ZH$ cross section from the recoil mass distribution of the $Z$ boson, which is independent of the Higgs decays and thus provides an absolute determination of the $HZZ$ coupling. With the leptonic $Z\to e^+e^-,\mu^+\mu^-$ decays and the much more abundant hadronic ones, the cross section will be measured with a precision of about 0.3\%, i.e.\ $g_{HZZ}$ at the 0.15\% level, and the Higgs mass will be determined from the recoil spectrum with an accuracy of about 4 MeV, to be compared with 12 MeV at the LCF with its lower luminosity~\cite{FCCFSR,LCVision}. This accuracy matters: the Higgs mass enters the SM predictions for the Higgs decay widths, in particular $\Gamma(H\to ZZ^*,WW^*)$ which vary by about 1\% for a 100 MeV change of $M_H$. The rates $\sigma(ZH)\times{\rm BR}(H\to X)$ are then measured in all visible channels, from the large $H\to b\bar b$ signal, measured at the few per--mille level, to the rare $\mu\mu$ and $Z\gamma$ decays, and the branching ratios follow in a model--independent way from the ratios $[\sigma(ZH) \times {\rm BR}(H\to X)]/\sigma(ZH)$. This is in contrast with the LHC, where only products of couplings, or ratios of couplings, can be determined without assumptions on the total width, and where the $c\bar c$ and $gg$ decays are hardly accessible.

\begin{figure}[!h]
\centering
\hspace*{5mm}
\begin{minipage}[c]{0.40\textwidth}
\centering
\includegraphics[width=\textwidth]{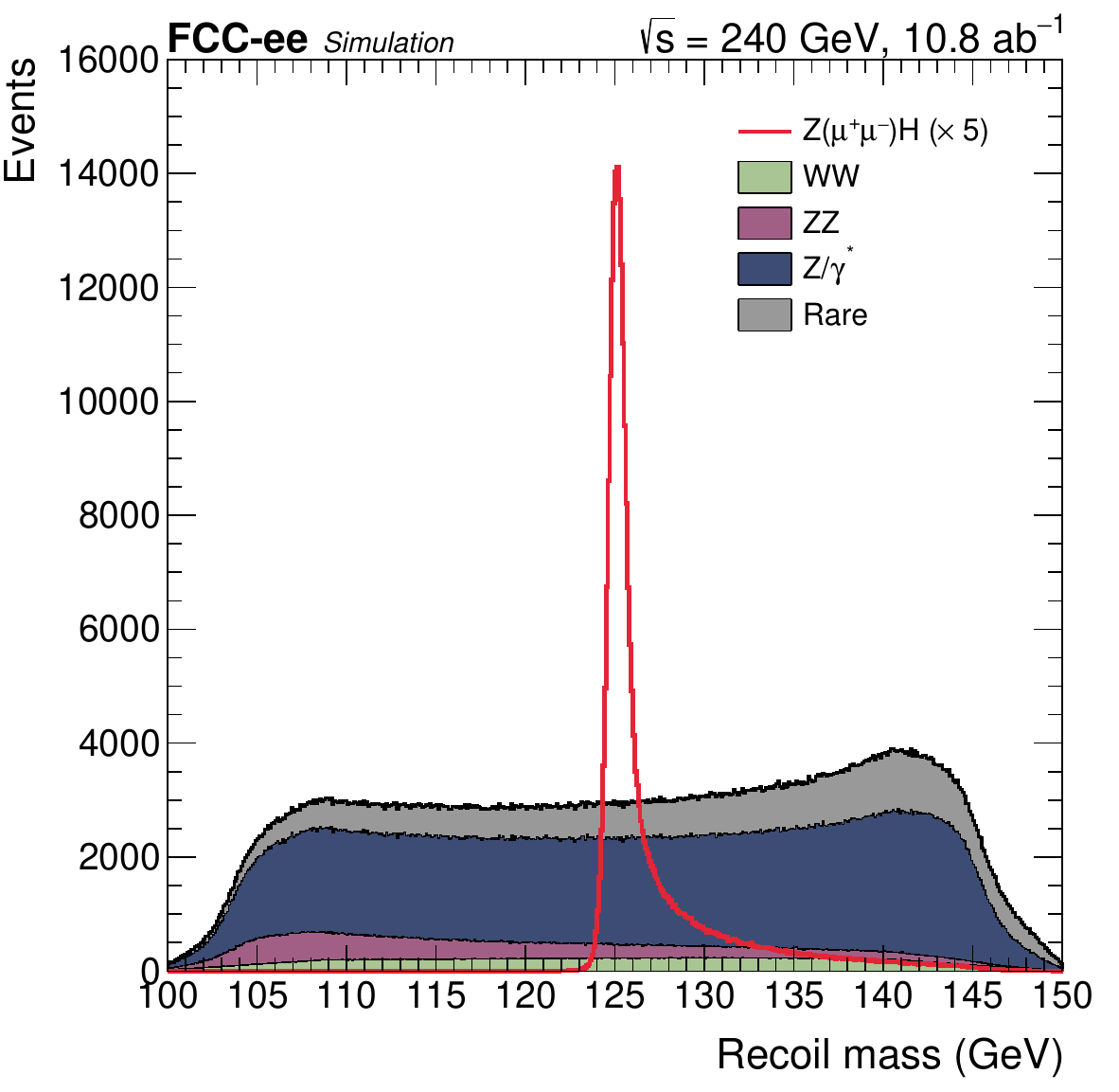}
\end{minipage}\hspace*{5mm}
\begin{minipage}[c]{0.57\textwidth}
\centering
\renewcommand{\arraystretch}{1.0}\setlength{\tabcolsep}{4pt}
{\footnotesize
\begin{tabular}{|l|c|c|c|}\hline
 & HL--LHC & FCC--ee & FCC--ee/hh \\ \hline
$\kappa_Z$ [\%]  & 1.3$^*$ & 0.10 & 0.10 \\
$\kappa_W$ [\%]  & 1.5$^*$ & 0.29 & 0.25 \\
$\kappa_b$ [\%]  & 2.5$^*$ & 0.49 & 0.45 \\
$\kappa_g$ [\%]  & 2$^*$   & 0.54 & 0.44 \\
$\kappa_\tau$ [\%] & 1.6$^*$ & 0.46 & 0.40 \\
$\kappa_c$ [\%]  & --      & 0.87 & 0.85 \\
$\kappa_\gamma$ [\%] & 1.6$^*$ & 1.1 & 0.30 \\
$\kappa_{Z\gamma}$ [\%] & 10$^*$ & 4.3 & 0.67 \\
$\kappa_t$ [\%]  & 3.2$^*$ & 3.1 & 0.75 \\
$\kappa_\mu$ [\%] & 4.4$^*$ & 3.3 & 0.42 \\
$|\kappa_s|$ [\%] & -- & $^{+29}_{-67}$ & $^{+29}_{-67}$ \\ \hline
$\Gamma_H$ [\%] & -- & 0.78 & 0.69 \\
BR$_{\rm inv}$ & $1.9\!\cdot\!10^{-2\,*}$ & $5\!\cdot\!10^{-4}$ & $2.3\!\cdot\!10^{-4}$ \\
BR$_{\rm unt}$ & $4\!\cdot\!10^{-2\,*}$ & $6.8\!\cdot\!10^{-3}$ & $6.7\!\cdot\!10^{-3}$ \\ \hline
\end{tabular}}
\end{minipage}
\vspace*{-.1mm}
\caption{Left: recoil mass distribution in $e^+e^-\to ZH\to \mu^+\mu^- H$ at FCC--ee with $\sqrt s=240$ GeV and 10.8 ab$^{-1}$, for the signal ($\times 5$) and the backgrounds~\cite{Li:2025ZH}. Right: expected precision on the Higgs couplings $\kappa_i$ and width $\Gamma_H$, and 95\%CL limits on the invisible and untagged branching ratios, at the HL--LHC (with $|\kappa_V|\le 1$, denoted by $^*$), at FCC--ee with the HL--LHC, and for the full FCC programme; a dash means that the parameter is fixed to its SM value~\cite{FCC:manifesto}.}
\label{Fig:recoil}
\vspace*{-3mm}
\end{figure}

This measurement has been studied in detail for FCC--ee with a simulation of the IDEA detector~\cite{Li:2025ZH}; the recoil mass spectrum in the $Z\to\mu^+\mu^-$ channel is shown in Fig.~\ref{Fig:recoil}. The backgrounds, mainly $ZZ$, $WW$ and $Z/\gamma^*\to \ell^+\ell^-$, are smooth below the peak, and $ZH$ events with leptons from the Higgs decay, e.g.\ $H\to ZZ^*\to\mu^+\mu^-X$, are counted as signal, with a negligible residual dependence on the Higgs branching ratios. The leptonic and hadronic channels give statistically dominated precisions of 0.52\% and 0.38\%, and the former also provide the Higgs mass~\cite{Eysermans:2026MH}. At higher energies, the smaller rate, the degraded lepton resolution and the larger $t$--channel backgrounds make the method less powerful: 1.3\% in the leptonic channels at $\sqrt s=365$ GeV~\cite{Li:2025ZH,Yan:2016xyx}.

The expected precision on the Higgs couplings, from a global fit in the $\kappa$ framework of the FCC--ee measurements at 240 and 365 GeV combined with the HL--LHC data, is given in the table of Fig.~\ref{Fig:recoil}~\cite{FCC:manifesto,deBlas:2019rxi}. The couplings to $Z$ and $W$ bosons are determined at the 0.1\% and 0.3\% level, those to $b$ quarks, gluons and $\tau$ leptons at 0.4--0.5\% and that to charm quarks, essentially out of reach at the LHC, at 0.7--0.9\%, partly limited by the parametric uncertainties on $m_b$, $m_c$ and $\alpha_s$. The couplings to photons, $Z\gamma$ and muons, and the top Yukawa coupling, accessed only through the $Hgg$ loop, remain at the few percent level as at the HL--LHC, and only FCC--hh brings them below the percent level, see \S\ref{sec:FCChh-SM}. Overall, the improvement compared to the HL--LHC is of one order of magnitude for the couplings to gauge bosons and third generation fermions. 

A dedicated run at $\sqrt s\!=\!M_H$ with a monochromatized beam is also being studied to probe the electron Yukawa coupling through resonant $e^+e^-\!\to\! H$ production at the level of its value, and the strange quark coupling could be constrained to a fraction of its value~\cite{FCCFSR}.

These precisions are adequate to probe the effects of new physics. For instance, in the decoupling regime of the MSSM, $\cos(\beta\!-\!\alpha)\!\approx\! M_Z^2\sin4\beta/(2M_A^2)$ and the $H$ couplings to down--type fermions deviate from their SM values by about $2M_Z^2/M_A^2$ at large $\tb$, i.e.\ by almost 2\% for $M_A\approx 1$ TeV~\cite{Tome2}, while the Higgs mixing with a heavy singlet reduces all couplings universally by $\cos\theta$. In composite Higgs models, the couplings to gauge bosons are reduced by a factor $\sqrt{1\!-\!\xi}$ with $\xi=v^2/f^2$, and a precision of 0.1\% on $\kappa_Z$ probes compositeness scales $f$ of several TeV. More generally, in the SMEFT, the Higgs measurements at FCC--ee, combined with the electroweak precision data, probe weakly coupled new physics scales of several TeV, and much higher for strong coupling ones~\cite{deBlas:2019rxi,FCCFSR,Durieux:2017rsg,Gu:2017ckc,Chen:2018shg}.

\noindent \underline{The total width and invisible Higgs decays}.

At lepton colliders, the total Higgs width can be determined in a model--independent way. In the simplest approach, the partial width $\Gamma(H\to ZZ^*)$ is computed from the $HZZ$ coupling determined from $\sigma(ZH)$, and the total width follows from the measured branching ratio, $\Gamma_H = \Gamma(H\to ZZ^*)/{\rm BR}(H\to ZZ^*)$. Since BR$(H\to ZZ^*)$ is only about 2.6\%, a better precision is obtained by also using the $H\to WW^*$ and $b\bar b$ channels, together with the $WW$ fusion process which gives the $HWW$ coupling, e.g.\ $\Gamma_H \propto \sigma(ZH)\,\sigma(\nu\bar\nu H\to\nu\bar\nu b\bar b)/[\sigma(ZH\to Zb\bar b)\,{\rm BR}(H\to WW^*)] \times (g_{HWW}/g_{HZZ})^2$. This is why the runs at 365 GeV, where the $WW$ fusion rate is larger, are important. The global fit leads to a precision of 0.78\% on $\Gamma_H$ at FCC--ee~\cite{FCC:manifesto}, to be compared with the indirect determination at the 20\% level from the off--shell Higgs production at the HL--LHC (\S\ref{sec:HLLHC-SM}).

Invisible Higgs decays are directly searched for in the $e^+e^-\to ZH$ process with $Z\to \ell^+\ell^-,q\bar q$, as a peak in the recoil mass distribution in events with nothing else in the detector. In the $Z\to \mu^+\mu^-$ channel, this is the peak of Fig.~\ref{Fig:recoil} at $M_H$, but with no other particle in the event. The FCC--ee will be sensitive to ${\rm BR}(H\to{\rm inv})$ down to $5\times 10^{-4}$ at 95\%CL, two orders of magnitude better than the HL--LHC (about 2\%) and approaching the SM rate of $H\to ZZ^*\to 4\nu$, $1.1\times 10^{-3}$, which will thus be observed~\cite{FCC:manifesto}. The impact on Higgs portal dark matter is discussed in \S\ref{sec:cosmo-DM}. In addition, the recoil technique allows one to constrain the decays into final states that are not tagged by the standard analyses, e.g.\ exotic decays into light hadronic states, with ${\rm BR}(H\to{\rm untagged})<0.7\%$~\cite{FCC:manifesto}. Many exotic Higgs decays, such as $H\to aa\to 4b, 2b2\tau, 4\tau$ with a light pseudoscalar $a$, or decays into long--lived particles, can be probed down to branching ratios of order $10^{-4}$ or below~\cite{FCCFSR}.

\noindent \underline{The spin and CP properties}.

\begin{figure}[!h]
\vspace*{-2mm}
\centering
\includegraphics[width=0.95\textwidth]{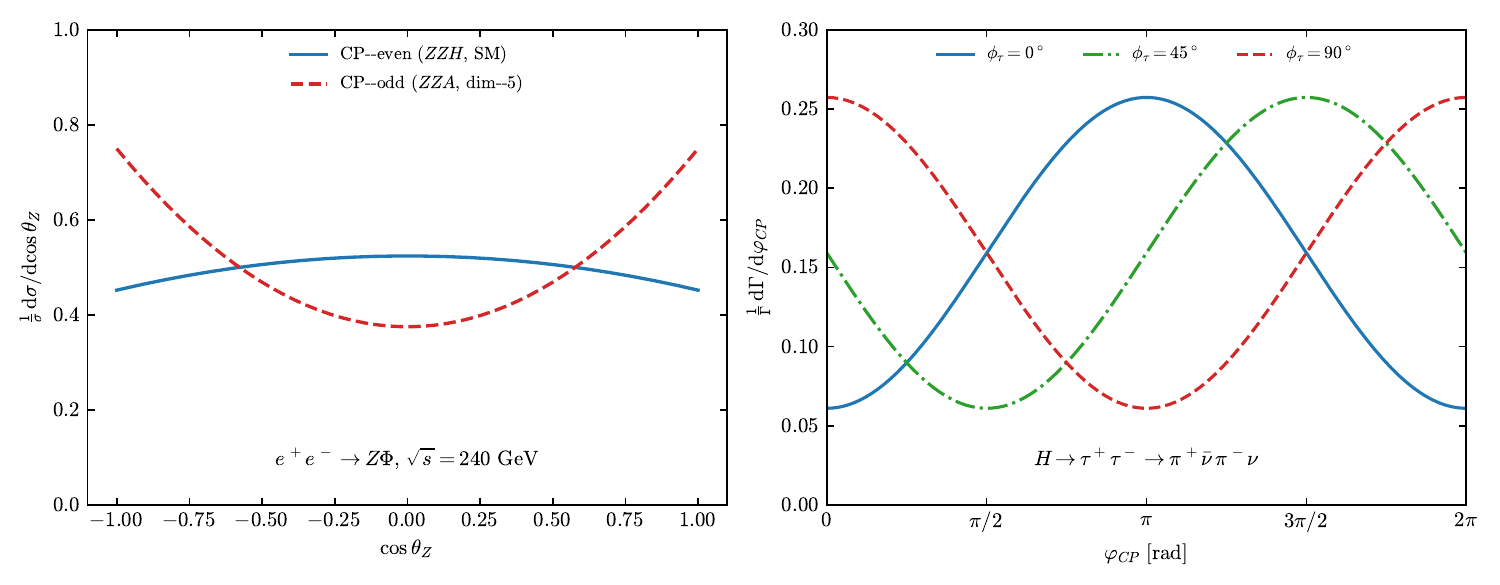}
\vspace*{-2mm}
\caption{Left: normalized angular distribution of the $Z$ boson in $e^+e^-\to Z\Phi$ at $\sqrt s=240$ GeV for a CP--even Higgs boson with SM couplings and for a CP--odd state coupled through the $\tilde b$ term of eq.~(\ref{eq:ZZHvertex}). Right: distribution of the angle $\varphi_{CP}$ between the $\tau$ decay planes in $H\to\tau^+\tau^-\to\pi^+\bar\nu\,\pi^-\nu$ for the CP--mixing angles $\phi_\tau=0$ (CP--even), $45^\circ$ and $90^\circ$ (CP--odd).}
\label{fig:CP-ee}
\vspace*{-2mm}
\end{figure}

The spin--zero and CP--even nature of the Higgs boson is already established at the LHC, and the question is now whether a small CP--violating component is present in its couplings. In $e^+e^-\to ZH$, the most general $ZZH$ vertex can be written as~\cite{Barger:1993wt}
\beq
\Gamma^{\mu\nu}_{ZZH}(k_1,k_2) = i g_Z M_Z \left[ a\, g^{\mu\nu} + b\, \frac{k_1^\nu k_2^\mu - k_1\cdot k_2\, g^{\mu\nu}}{M_Z^2} + \tilde b\, \frac{\epsilon^{\mu\nu\rho\sigma}k_{1\rho}k_{2\sigma}}{M_Z^2} \right] ,
\label{eq:ZZHvertex}
\eeq
where $k_{1,2}$ are the $Z$ momenta, $a=1$ and $b=\tilde b=0$ in the SM at tree level, $b$ is a CP--even contribution from higher dimensional operators and $\tilde b$ a CP--odd one. For a pure CP--even state, the angular distribution of the $Z$ boson is ${\rm d}\sigma/{\rm d}\cos\theta\propto \lambda\sin^2\theta+8M_Z^2/s$, while for a CP--odd state coupled through the $\tilde b$ term it is ${\rm d}\sigma/{\rm d}\cos\theta\propto 1+\cos^2\theta$, a consequence of the transverse polarization of the $Z$ boson in this case; the two distributions are compared in the left panel of Fig.~\ref{fig:CP-ee} at $\sqrt s=240$ GeV. A small CP--odd admixture is more efficiently probed through the interference with the SM amplitude, which is linear in $\tilde b$ and generates CP--odd observables, such as a forward--backward asymmetry in the angle $\phi$ between the production plane and the decay plane of the $Z$ boson, or triple products of the final state momenta~\cite{Barger:1993wt}. At the FCC--ee, the sensitivity to CP--violating $HZZ$ couplings is about an order of magnitude better than at the HL--LHC~\cite{Pilkington:2025}.

The most sensitive probe of CP violation in the Higgs sector at lepton colliders is the $H\tau\tau$ coupling. Writing the Yukawa interaction as ${\cal L}=-\frac{m_\tau}{v}\kappa_\tau H\bar\tau(\cos\phi_\tau+i\gamma_5\sin\phi_\tau)\tau$, the CP--mixing angle $\phi_\tau$ is measured from the correlation between the $\tau$ decay planes. For the decays $\tau^\pm\to\pi^\pm\nu$, the distribution of the angle $\varphi_{CP}$ between the decay planes in the Higgs rest frame is ${\rm d}\Gamma/{\rm d}\varphi_{CP}\propto 1-\frac{\pi^2}{16}\cos(\varphi_{CP}-2\phi_\tau)$, so that the position of the minimum directly gives $\phi_\tau$, as shown in the right panel of Fig.~\ref{fig:CP-ee}; the $\tau\to\rho\nu$ and $a_1\nu$ decays, with a smaller analyzing power after reconstruction of the neutral pions, add to the sensitivity. Since the Higgs rest frame is fully reconstructed in $e^+e^-\to ZH$, a precision of about $4^\circ$ on $\phi_\tau$ was obtained for a linear collider with 2 ab$^{-1}$ at 250 GeV~\cite{Jeans:2018anq}, and a similar or better precision is expected at the FCC--ee and CEPC with their larger samples, compared to about $5^\circ$ in the most optimistic HL--LHC scenario (\S\ref{sec:HLLHC-SM}). The CP structure of the top Yukawa coupling is, instead, accessible only at higher energies in $e^+e^-\to t\bar tH$, through the threshold behavior of the cross section and the polarization of the top quarks, or at FCC--hh.

\subsubsection{The Tera--$Z$ run: electroweak precision and light pseudoscalars}
\label{sec:ee-TeraZ}

\noindent \underline{Electroweak precision tests}.

With $6\times 10^{12}$ $Z$ bosons, i.e.\ $10^5$ times the LEP sample, and the precise determination of the beam energy by resonant depolarization, a unique feature of circular colliders, the Tera--$Z$ run will improve the electroweak precision observables by one to two orders of magnitude: the $Z$ width will be measured almost 200 times more precisely than at LEP, the hadronic peak cross section 40 times more precisely, the effective weak mixing angle $\sin^2\theta_W^{\rm eff}$ with a precision almost a hundred times better, and $\alpha_s(M_Z^2)$ at the 0.1\% level; the electromagnetic coupling $\alpha(M_Z^2)$ will be determined directly from the forward--backward asymmetries just below and above the $Z$ pole~\cite{FCCFSR,FCC:manifesto}. The scan of the $WW$ threshold will give the $W$ mass with an uncertainty of about 0.25 MeV, fifty times better than the present world average, and the $t\bar t$ threshold scan the top mass with an experimental precision of a few MeV (\S\ref{sec:ee-365}).

\begin{figure}[!h]
\centering
\includegraphics[width=0.92\textwidth]{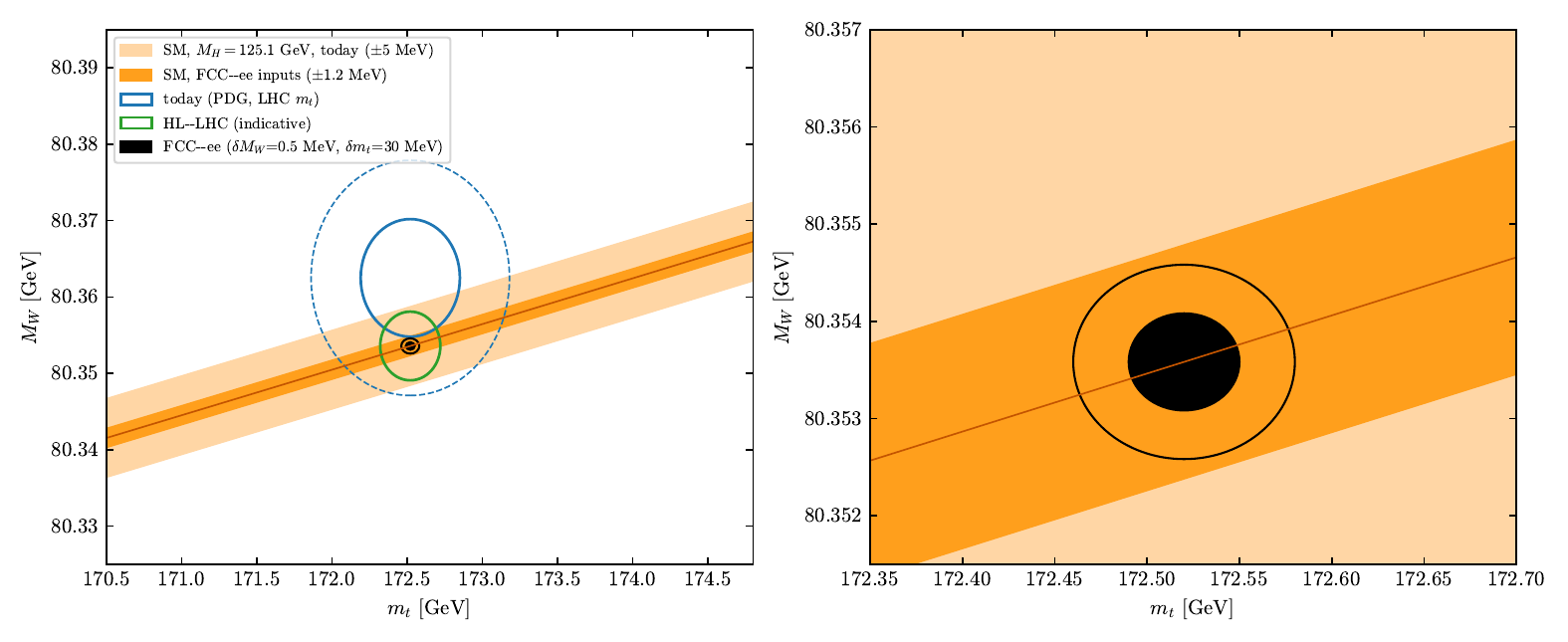}
\vspace*{-2mm}
\caption{The SM prediction for $M_W$ as a function of $m_t$ for $M_H=125.1$ GeV, with the present uncertainty from $\Delta\alpha_{\rm had}^{(5)}$, $M_Z$, $\alpha_s$ and the missing higher orders (light band) and the one expected with the FCC--ee inputs and three--loop calculations (dark band), obtained with the parameterization of Ref.~\cite{Awramik}. Shown are the present measurements, $M_W=80.3625\pm0.0077$ GeV and $m_t=172.52\pm0.33$ GeV (1 and $2\sigma$), an indicative HL--LHC projection and the FCC--ee expectation with $\delta M_W=0.5$ MeV and $\delta m_t=30$ MeV, centered on the SM prediction. The right panel is a zoom on the FCC--ee region.}
\label{fig:MWmt-FCCee}
\vspace*{-.1cm}
\end{figure}

These measurements allow for a test of the SM at the quantum level, in which, as at LEP, the effects of the top quark and of the Higgs enter through the radiative corrections. The sensitivity is illustrated by the dependence of $M_W$ and $\sin^2\theta_W^{\rm eff}$ on the top and Higgs masses, which, from the parameterizations of Ref.~\cite{Awramik}, reads around the present central values
\bea
\delta M_W &\simeq & 6.0~{\rm MeV} \times \frac{\delta m_t}{1~{\rm GeV}} - 58~{\rm MeV}\times \frac{\delta M_H}{M_H} - 1.8~{\rm MeV} \times \frac{\delta \Delta\alpha^{(5)}_{\rm had}}{10^{-4}} \, , \nonumber \\
\delta \sin^2\theta_W^{\rm eff} &\simeq & -3.1 \times 10^{-5} \times \frac{\delta m_t}{1~{\rm GeV}} + 4.8\times 10^{-4} \times \frac{\delta M_H}{M_H} + 3.5 \times 10^{-5} \times \frac{\delta \Delta\alpha^{(5)}_{\rm had}}{10^{-4}} \, .
\label{eq:EWsens}
\eea
With $\delta M_W \approx 0.5$ MeV and an uncertainty on $\sin^2\theta_W^{\rm eff}$ of a few $10^{-6}$, the parametric uncertainty from the hadronic vacuum polarization, reduced to $\delta\Delta\alpha_{\rm had}^{(5)}\approx 3\times 10^{-5}$ by the direct measurement of $\alpha(M_Z^2)$, and assuming that the theoretical uncertainty on the SM predictions is reduced to about 1 MeV on $M_W$ and $10^{-5}$ on $\sin^2\theta_W^{\rm eff}$ by three--loop calculations~\cite{FCCFSR}, we estimate that the electroweak fit will determine the top quark mass indirectly with an uncertainty of about 0.2 GeV, and the Higgs mass with an uncertainty of about 2 GeV, compared to $\pm 20$ GeV today (Table~\ref{tab:MHobs}). The comparison with the direct measurements, $\delta m_t\approx 30$ MeV and $\delta M_H \approx 4$ MeV, will thus test the SM at the level of its two--loop electroweak corrections and probe new physics affecting the gauge boson self--energies, such as the oblique $S$ and $T$ parameters, or the contributions of new heavy states, up to scales of several tens of TeV~\cite{FCCFSR,BlasEW2026}. This is illustrated in Fig.~\ref{fig:MWmt-FCCee} which shows, in the $[m_t,M_W]$ plane, the present measurements and those expected at FCC--ee, together with the SM prediction for $M_H=125.1$ GeV and its present and future uncertainties.

\noindent \underline{Light pseudoscalars at the Tera--$Z$}.

The huge $Z$ sample also opens a window on light and feebly coupled particles: heavy neutral leptons, dark photons, light scalars and axion--like particles (ALPs)~\cite{FCCFSR}. A particularly interesting case for Higgs physics is that of a light pseudoscalar $A$ with the Yukawa couplings of the CP--odd Higgs boson of a 2HDM, $g_{Aff}=\cot\beta$ or $\tan\beta$ depending on the fermion type and on the Type I, II, X, Y configuration, and no tree--level couplings to gauge bosons, all being generated by fermion loops. This ``minimal ALP model'' is the common low--energy limit of the 2HDM in the alignment limit with heavy $H,H^\pm$ states, of the 2HD+a model of \S\ref{sec:2.3.2} and of the NMSSM with a light pseudoscalar, and it depends only on $M_A$ and $\tb$~\cite{Arcadi:2026mAm}. Its couplings to electroweak gauge bosons being loop suppressed, the decay $Z\to A\gamma$, which is the standard probe of ALPs coupled to gauge bosons~\cite{Bauer:2018uxu}, is extremely small. Instead, the pseudoscalar is produced by radiation off heavy fermions, $Z\to b\bar bA,\, \tau^+\tau^- A, c\bar cA$~\cite{Djouadi:1991tka,Djouadi:1992gp}, a process which directly probes its Yukawa couplings, independently of the loop--induced interactions and of the scalar potential.

\begin{figure}[!h]
\vspace*{-2mm}
\centering
\includegraphics[width=0.6\textwidth]{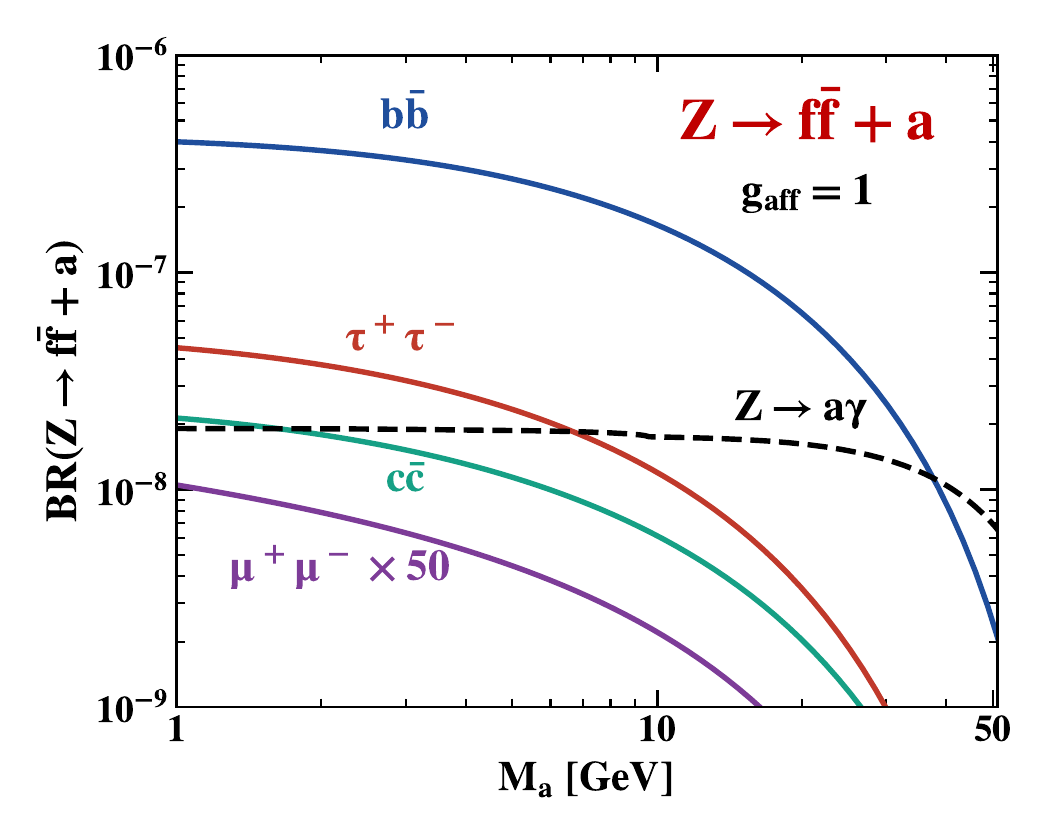}
\vspace*{-4mm}
\caption{Branching ratios of the decays $Z\to b\bar bA$, $\tau^+\tau^-A$ and $c\bar cA$ as a function of $M_A$ for unit reduced Yukawa couplings, compared to the loop--induced decay $Z\to A\gamma$ for $g_{Aff}=1$ for all fermions (dashed line); from Ref.~\cite{Arcadi:2026mAm}.}
\label{fig:ALP-Z}
\vspace*{-3mm}
\end{figure}

The branching ratios for unit reduced couplings are shown in Fig.~\ref{fig:ALP-Z}: the ratio $\Gamma(Z\to b\bar bA)/\Gamma(Z\to b\bar b)$ is about $10^{-6}$ for $M_A\lsim 10$ GeV and $2\times 10^{-7}$ at 30 GeV, while the loop--induced decay $Z\to A\gamma$ is more than an order of magnitude smaller for light $A$ states and grows much more slowly with $\tb$. At LEP, OPAL obtained the limit $|g_{Abb}|\lsim 9$--14 for $M_A=4$--12 GeV, which only excludes $\tb\gsim 10$--15 in the Type II configuration. With $6\times 10^{12}$ $Z$ bosons, about $10^6$ $Z\to b\bar bA$ events would be produced for unit couplings and $M_A=10$ GeV, and the Yukawa couplings $g_{Abb}$ and $g_{A\tau\tau}$ can be probed down to values of order $10^{-2}$--$10^{-1}$, depending on the assumptions on the backgrounds. This covers most of the $[M_A,\tb]$ parameter space for masses below a few tens of GeV in the four configurations, including regions that are not accessible to the LHC searches for $A\to\mu^+\mu^-$ resonances or to radiative $\Upsilon$ decays~\cite{Arcadi:2026mAm}. For ALPs with direct couplings to photons and $Z$ bosons, the $Z\to a\gamma\to 3\gamma$ decay and the $e^+e^-\to \gamma a$ process at the $Z$ pole will improve the LEP limits on the corresponding Wilson coefficients by orders of magnitude~\cite{Bauer:2018uxu,FCCFSR}. These searches, which require no dedicated run, provide an additional argument for the Tera--$Z$ program.

\clearpage
\subsubsection{The FCC--ee at 365 GeV: top quark and Higgs self--coupling}\vspace*{-3mm}
\label{sec:ee-365}

~~~\underline{Improvements of the Higgs measurements}.

At $\sqrt s=365$ GeV, with 2.7 ab$^{-1}$ of data, the FCC--ee will produce $3.7\times 10^5$ $ZH$ events and almost $10^5$ events from $WW$ and $ZZ$ fusion (Table~\ref{tab:FCCee-runs}). The latter are essential for the determination of the $HWW$ coupling and, through the relation discussed above, of the total width, which would be determined with a precision of only a few percent with the 240 GeV run alone; the combination of the two energies is also needed to separate the effects of the various operators in the SMEFT, as the $ZH$ cross section probes different combinations of them at different energies~\cite{deBlas:2019rxi,FCCFSR}. The precisions of Fig.~\ref{Fig:recoil}, in particular the 0.78\% on $\Gamma_H$ and the 0.3\% on $\kappa_W$, are those obtained from the combination of the two runs.

The two energies are also needed for the indirect determination of the trilinear Higgs coupling from its loop effects on single Higgs production~\cite{McCullough:2013rea}. At next--to--leading order, a modification $\kappa_\lambda$ of the self--coupling changes the $ZH$ cross section by $\delta\sigma_{ZH}/\sigma_{ZH}\approx 0.017\,(\kappa_\lambda-1)$ at 240 GeV, a coefficient which decreases with energy, while the $\nu\bar\nu H$ rate has a different dependence. With a single energy, $\kappa_\lambda$ cannot be disentangled from a change of the $HZZ$ coupling, but the combination of the 240 and 365 GeV measurements leads to a precision of about 28\% from FCC--ee alone, and 18\% in combination with the HL--LHC~\cite{FCCFSR,FCC:manifesto}.

\underline{The top quark mass and the stability of the electroweak vacuum}.

The scan of the $t\bar t$ threshold, with 0.42 ab$^{-1}$ at energies between 340 and 350 GeV, and the run at 365 GeV, with $2\times10^6$ $t\bar t$ pairs, will allow precise measurements of the top quark properties~\cite{FCCFSR}. Near threshold, the cross section is determined by the formation of would--be toponium states and is computed in non--relativistic QCD at N$^3$LO~\cite{Beneke:2015kwa}; its shape determines the top mass in a short--distance scheme, such as the potential subtracted or $\overline{\rm MS}$ mass, with an experimental uncertainty of about 6.5 MeV and a total uncertainty of about 30 MeV when the theoretical and parametric uncertainties, from $\alpha_s$ in particular, are included~\cite{FCC:manifesto}. This is an improvement by an order of magnitude over the HL--LHC and, more importantly, the measured mass is theoretically well defined, in contrast to the mass parameter extracted from the kinematical reconstruction at hadron colliders whose relation to the pole mass has an uncertainty of a few hundred MeV (\S\ref{sec:1.3}). The top width, the top Yukawa coupling, which affects the threshold cross section through Higgs exchange between the top quarks and could be determined at the 10\% level~\cite{Defranchis:2025}, and the electroweak $Zt\bar t$ and $\gamma t\bar t$ couplings at 365 GeV will also be measured.

\begin{figure}[!h]
\centering
\includegraphics[width=0.98\textwidth]{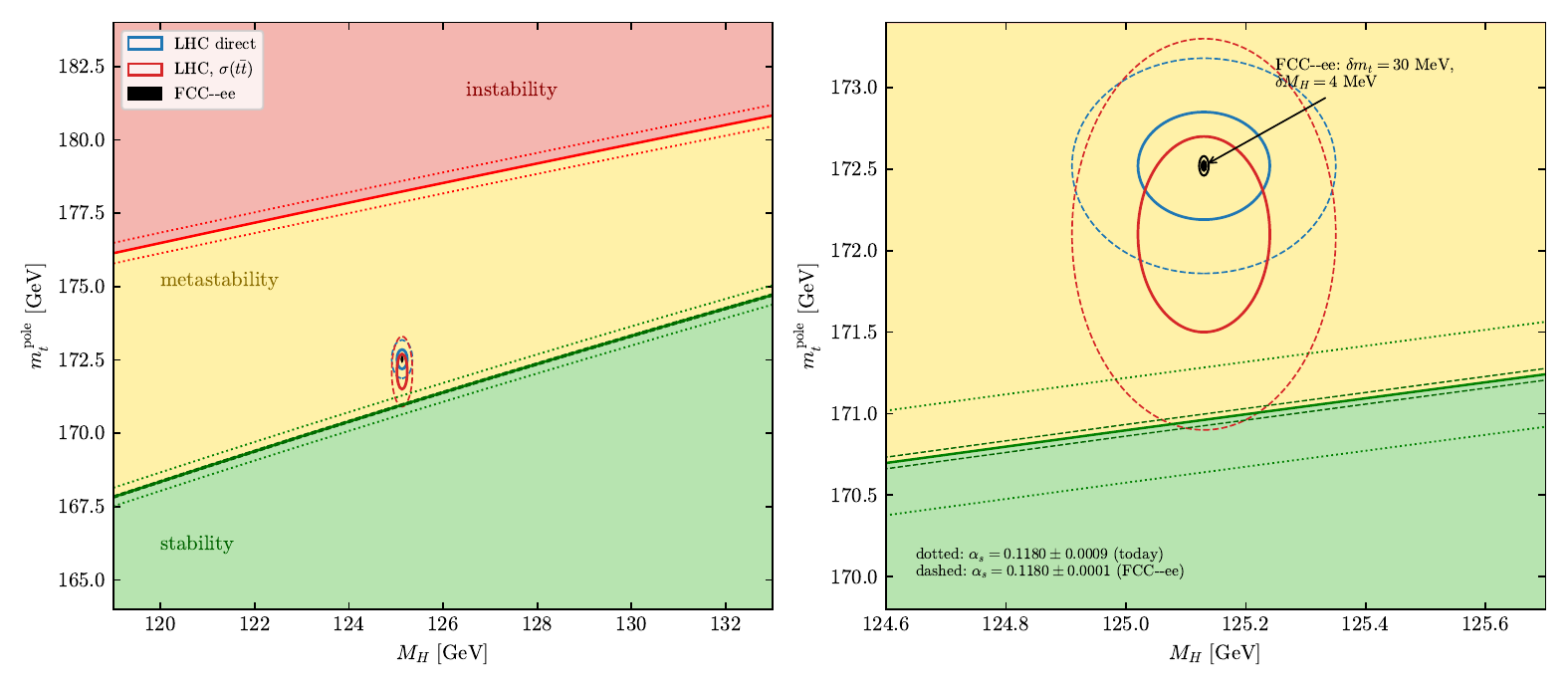}
\vspace*{-2mm}
\caption{The regions of absolute stability (green), metastability (yellow) and instability (red) of the electroweak vacuum in the $[M_H,m_t^{\rm pole}]$ plane for $\alpha_s(M_Z)=0.1180$, with the dotted lines corresponding to $\delta\alpha_s=\pm0.0009$ (today) and the dashed ones to $\delta\alpha_s=\pm0.0001$ (FCC--ee), together with the 1 and 2$\sigma$ ellipses for the present Higgs mass and the top mass from direct measurements (blue) and from the $t\bar t$ cross section (red), and the FCC--ee expectation with $\delta m_t=30$ MeV and $\delta M_H=4$ MeV (black). Two--loop running with NNLO matching~\cite{Buttazzo}, normalized to eq.~(\ref{eq:stab}). The right panel is a zoom on the region of the measurements.}
\label{fig:stab-FCCee}
\vspace*{-3mm}
\end{figure}

As discussed in chapter~1 and shown in Fig.~\ref{fig:stab}, the top mass is the crucial input for the fate of the electroweak vacuum~\cite{Buttazzo,Degrassi}. In Fig.~\ref{fig:stab-FCCee}, we show the regions of absolute stability, metastability and instability in the $[M_H, m_t^{\rm pole}]$ plane, obtained with the two--loop RGEs  and NNLO matching as in Fig.~\ref{fig:stab}, together with the present measurements and the FCC--ee expectation, $\delta m_t\!=\!30$ MeV and $\delta M_H\!=\!4$ MeV; the uncertainty on $\alpha_s$, which shifts the stability boundary by about 0.3 GeV in $m_t$ for $\delta\alpha_s\!=\!10^{-3}$, is reduced to a negligible level with $\delta\alpha_s\!=\!10^{-4}$. With the present central value of the top mass, the experimental uncertainty of the FCC--ee would place the measured point about 50 standard deviations away from the stability boundary, so that the dominant uncertainty would become the theoretical one on the stability bound, $\pm0.3\;$GeV on $M_H$ i.e.\ $\pm0.15\;$GeV on $m_t$, which will have to be reduced by higher order calculations. Note that since the stability analysis uses the $\overline{\rm MS}$ top Yukawa coupling, the conversion to the pole mass is not needed when the $\overline{\rm MS}$ mass is directly extracted from the threshold scan, which avoids the renormalon ambiguity of $m_t^{\rm pole}$.

\underline{The $t\bar t$ threshold and the CP nature of the top Yukawa coupling}.

The $t\bar t$ threshold cross section is also sensitive to the Higgs boson itself: the exchange of the $H$ boson between the slowly moving top quarks generates an attractive Yukawa interaction that enhances the cross section~\cite{Strassler:1990nw}. For $M_H=125$ GeV, the range of this interaction, $1/M_H$, is much shorter than the Bohr radius of the $t\bar t$ system, $1/(m_t\alpha_s)$, and the effect is a short--distance correction to the $\gamma^*,Z\to t\bar t$ vertex which factorizes from the QCD Coulomb dynamics~\cite{Beneke:2015lwa}; it increases the cross section near threshold by about 6\% in the SM. This allows one to determine the top Yukawa coupling from the threshold scan, with a statistical precision of about 2\% at FCC--ee~\cite{Defranchis:2025}.

\begin{figure}[!h]
\centering
\includegraphics[width=0.48\textwidth]{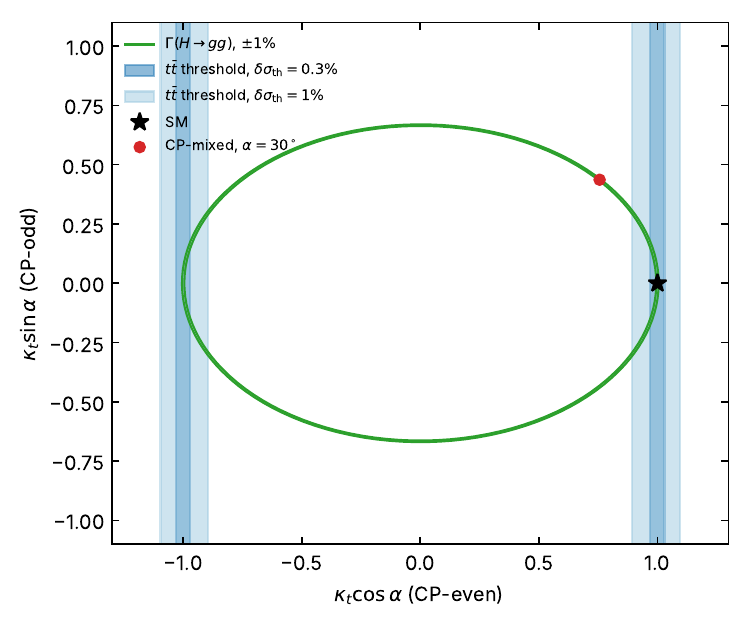}
\includegraphics[width=0.48\textwidth]{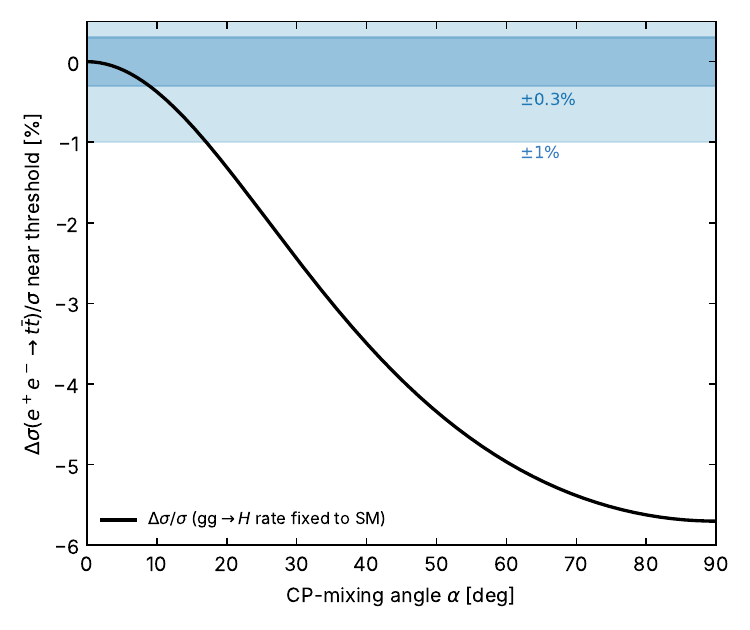}
\vspace*{-2mm}
\caption{Left: constraints in the plane of the CP--even and CP--odd top Yukawa couplings from the $e^+e^-\to t\bar t$ threshold cross section, for theoretical uncertainties of 0.3\% and 1\%, and from the $H\to gg$ width ($\pm1\%$); the SM point and a CP--mixed example with $\alpha=30^\circ$ and an SM--like $gg$ rate are indicated. Right: deviation of the threshold cross section from its SM value as a function of the CP--mixing angle $\alpha$, with $\kappa_t$ fixed by requiring an SM--like $H\to gg$ rate; the bands show uncertainties of $\pm0.3\%$ and $\pm1\%$~\cite{Djouadi:2026ttCP}.}
\label{fig:ttCP}
\vspace*{-3mm}
\end{figure}

A remarkable feature of this effect is that it is specific to a CP--even coupling. Writing the $Htt$ interaction as $-\frac{m_t}{v}\kappa_t H\bar t(\cos\alpha+i\gamma_5\sin\alpha)t$, we have evaluated the one--loop correction to the vector vertex at threshold for the exchange of a scalar and of a pseudoscalar boson of mass 125 GeV with the same coupling strength~\cite{Djouadi:2026ttCP}. While the scalar exchange gives $\delta\sigma/\sigma\simeq+6.0\%$, the pseudoscalar one gives only $-0.08\%$: as the pseudoscalar couples to the spins of the top quarks, its exchange in the spin--triplet $S$--wave state produced through $\gamma^*/Z$ is suppressed by the top velocity, the long--range part being repulsive and of relative size $M^2/(12m_t^2)$ and partly compensated by a contact term. Since the scalar--pseudoscalar interference does not contribute to the total cross section, one has
\beq
\frac{\delta\sigma}{\sigma}(e^+e^-\to t\bar t)\Big|_{\rm threshold}\simeq \kappa_t^2\left(6.0\%\times\cos^2\alpha-0.08\%\times\sin^2\alpha\right),
\label{eq:ttCP}
\eeq
and the threshold cross section measures the CP--even component of the coupling, $\kappa_t^2\cos^2\alpha$, being practically blind to the CP--odd one. Combined with a measurement that weights the two components differently, it becomes a CP discriminant. At the FCC--ee, the natural choice is the $H\to gg$ partial width, which is proportional, in the heavy top limit and in the absence of new colored particles, to $\kappa_t^2(\cos^2\alpha+2.25\sin^2\alpha)$, the CP--odd top loop amplitude being 3/2 times the CP--even one; the use of this property of the gluon--fusion rate to constrain a CP--odd component of the top Yukawa coupling was proposed soon after the Higgs discovery~\cite{Freitas:2012kw,Djouadi:2013qya,Brod:2013cka} and is now a standard ingredient of global fits~\cite{Bahl:2020wee}. As illustrated in Fig.~\ref{fig:ttCP}, for an SM--like $H\to gg$ rate, a CP--mixed coupling requires a larger $\kappa_t$ and a smaller CP--even component, and reduces the threshold cross section by $\Delta\sigma/\sigma\simeq -7.5\%\times\sin^2\alpha$ for small $\alpha$, e.g.\ by 2.4\% for $\alpha=30^\circ$. With a precision of 0.3\% (1\%) on the predicted threshold cross section, the CP--mixing angle would be constrained to $|\alpha|\lsim 9^\circ$ ($17^\circ$) at $1\sigma$.

The statistical precision of the FCC--ee threshold scan is sufficient for this analysis and $\alpha_s$ will be known to 0.1\% from the Tera--$Z$ run; the limitation is theoretical, the present N$^3$LO QCD scale uncertainty of a few percent on the threshold cross section translating into an uncertainty of about 30\% on $\kappa_t$~\cite{Defranchis:2025}. If the theoretical precision can be brought to the 0.3--1\% level, which is also the goal for the top mass and Yukawa measurements, the method would provide a sensitivity to the CP--mixing angle comparable to that of the HL--LHC, in a completely different way: it uses a single inclusive observable, the total $t\bar t$ rate measured anyway in the FCC--ee top run, requires no reconstruction of top spins or Higgs decays, and is free of the Higgs branching ratios. It measures, however, only $\cos^2\alpha$ and not the sign of $\alpha$, and it is not a CP--odd observable; it is thus complementary to the genuine CP--violating observables in $t\bar t$ spin correlations and in $t\bar tH$ production. Note also that the pseudoscalar contribution remains negligible above threshold: at 365 GeV, where the top velocity is $\beta\approx 0.33$, it amounts to $-0.02\%$, compared to $+3.8\%$ for a scalar~\cite{Djouadi:2026ttCP}.

\underline{Higgs pair production at 365 GeV?}

\begin{figure}[!h]
\centering
\includegraphics[width=0.98\textwidth]{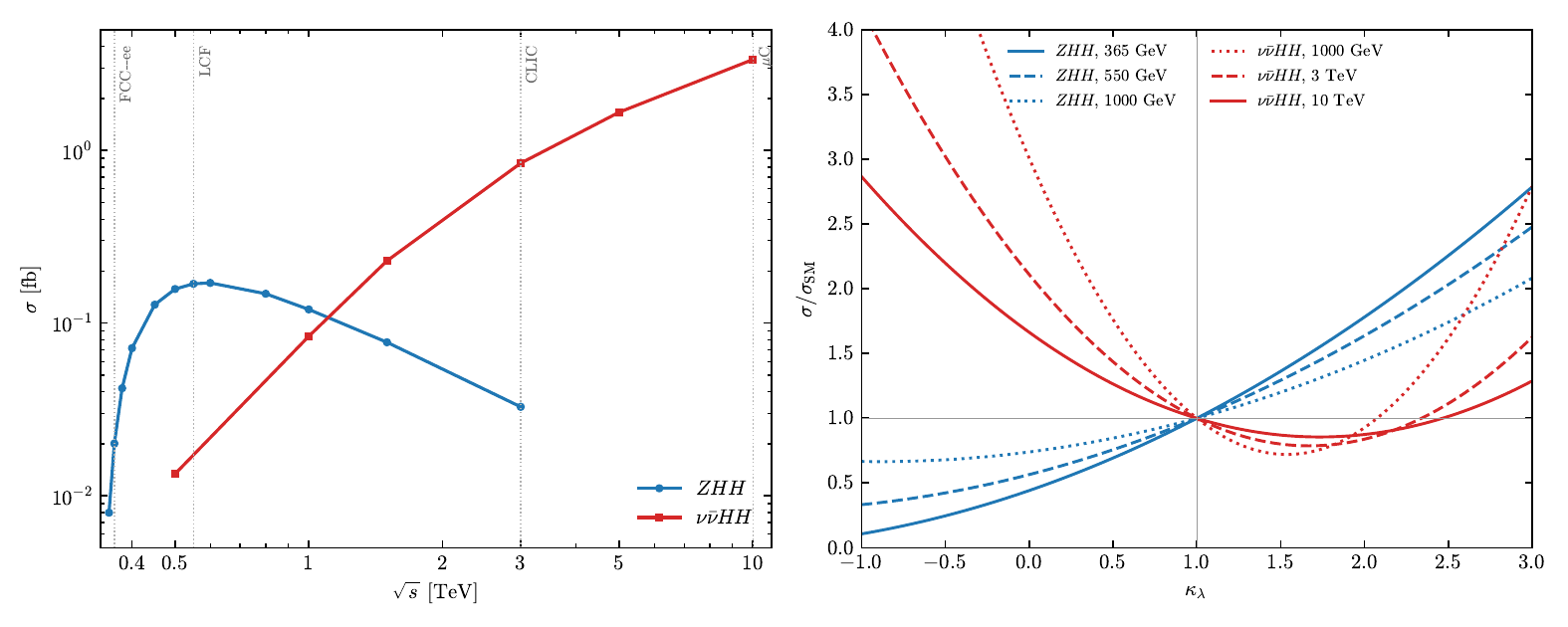}
\vspace*{-2mm}
\caption{Left: the cross sections for double Higgs production in $e^+e^-$ (or $\mu^+\mu^-$) collisions, $\ell^+\ell^-\to ZHH$ and $\ell^+\ell^-\to\nu\bar\nu HH$ (including the $ZHH$, $Z\to\nu_e\bar\nu_e$ contribution) as a function of $\sqrt s$ for $M_H=125$ GeV, at leading order with unpolarized beams and without initial state radiation. Right: the cross sections as a function of $\kappa_\lambda$ normalized to their SM values, for $ZHH$ at $\sqrt s=365$, 550 GeV and 1 TeV and $\nu\bar\nu HH$ at $\sqrt s=1$, 3 and 10 TeV. Obtained with MadGraph5\_aMC@NLO~\cite{Alwall:2014hca}.}
\label{fig:ee-HH}
\vspace*{-3mm}
\end{figure}

The double Higgs--strahlung process $e^+e^-\to ZHH$ has a threshold at $\sqrt s=M_Z+2M_H\approx 341$ GeV and is therefore kinematically open at the highest FCC--ee energy. Its cross section, which we have computed at leading order with MadGraph5\_aMC@NLO~\cite{Alwall:2014hca} with a modified trilinear coupling, is shown in the left panel of Fig.~\ref{fig:ee-HH} as a function of $\sqrt s$, together with that of $e^+e^-\to\nu\bar\nu HH$, and the right panel shows their dependence on $\kappa_\lambda$ normalized to the SM rates. At $\sqrt s=365$ GeV, the sensitivity to the self--coupling is actually larger than at higher energies, ${\rm d}\ln\sigma/{\rm d}\kappa_\lambda\approx 0.67$ compared to 0.54 at 550 GeV, as the diagram with the $s$--channel Higgs propagator is less suppressed close to threshold. However, the cross section is only $\sigma(ZHH)\approx 0.02$ fb at leading order, and 0.015 fb when initial state radiation is included, eight to ten times smaller than at 550 GeV, so that the 2.7 ab$^{-1}$ of the 365 GeV run produce only about 40 events. This possibility was noted, but dismissed, in Ref.~\cite{DiVita:2017vrr} for a run at 350 GeV, where the cross section is only a few ab. In a dedicated study~\cite{Djouadi:2026ZHH}, we have estimated that, in the most favorable $ZHH\to Zb\bar bb\bar b$ channel complemented by the $b\bar bWW^*$ and $b\bar b\tau\tau$ ones, about 4--5 signal events would be selected on a background of similar size, dominated by $ZZH$ and $t\bar t$ production; scaling the full--simulation studies performed at linear colliders gives a similar result. This would lead to a $2\sigma$ evidence for Higgs pair production and to a direct determination $\delta\kappa_\lambda\approx 0.6$--1.0, together with the bound $\kappa_\lambda\lsim 2.6$ at 95\%CL. This is not competitive with the indirect determination, but it is complementary to it, being a direct tree--level probe of the $HHH$ vertex, much less dependent on the assumptions of the global fit and particularly sensitive to large positive values of $\kappa_\lambda$, as expected in scenarios with a strong first--order phase transition. The precision would improve to $\delta\kappa_\lambda\approx 0.35$--0.6 with 8 ab$^{-1}$ at 365 GeV. As the cross section rises steeply above 365 GeV, reaching 0.06 fb at 400 GeV with ISR, a modest increase of the FCC--ee energy would help: although the luminosity of a circular collider decreases like $E^{-4}$, a $3\sigma$ determination, $\delta\kappa_\lambda=1/3$, would require 6--15 years at 400 GeV, an energy increase of about 10\% as achieved at LEP2~\cite{Djouadi:2026ZHH}. A direct measurement at the 10\% level requires a linear collider at 500--600 GeV with several ab$^{-1}$, as discussed below.

\subsubsection{Linear colliders at higher energies: ILC/LCF and CLIC}\vspace*{-2mm}
\label{sec:ee-LC}

~~~~\underline{The SM--like Higgs boson}.

The main asset of linear colliders is the possibility to increase the energy in stages: the LCF at CERN would start at 250 GeV and be upgraded to 550 GeV, and possibly 1 TeV, with polarized electron and positron beams, while CLIC would run at 380 GeV, 1.5 TeV and 3 TeV~\cite{LCVision,LCF:2025,Linssen:2012hp}. As shown in Fig.~\ref{Fig:BLHC3}, the $WW$ fusion process becomes dominant above $\sqrt s\approx 450$ GeV, with cross sections of about 200 fb at 1 TeV and 500 fb at 3 TeV for unpolarized beams, enhanced by a factor of up to 2.3 with a left--handed polarized $e^-$ beam. These large samples, together with the Higgs--strahlung ones at lower energy, improve the determination of the $HWW$ coupling and of the total width, and give access to rare decays such as $H\to\mu^+\mu^-, \gamma\gamma$ at the level of a few percent. Beam polarization, which allows one to vary the relative weight of the $Z$ and $W$ exchanges and to reduce the backgrounds, provides additional handles on the Lorentz structure of the Higgs couplings in the SMEFT~\cite{LCVision}.

Above about 500 GeV, the $e^+e^-\to t\bar tH$ process is open and the top Yukawa coupling is measured directly: with 4 ab$^{-1}$ at 550 GeV, a precision of 2.8\% is expected, 2\% with 8 ab$^{-1}$, and about 1\% at 1 TeV~\cite{LCF:2025,LCVision}; the energy dependence of the cross section near threshold and the top polarization give access to the CP properties of the $Ht\bar t$ coupling. The cross section rises steeply above threshold and is about four times larger at 550 GeV than at 500 GeV, which motivated the choice of the energy of the second LCF stage.

The direct measurement of the trilinear Higgs coupling is the other main goal of the high--energy stages. As shown in Fig.~\ref{fig:ee-HH}, the double Higgs--strahlung cross section reaches its maximum of about 0.17 fb around $\sqrt s=550$--600 GeV, while $WW$ fusion into Higgs pairs dominates above 1 TeV, reaching about 1 fb at 3 TeV. The sensitivities of the two processes to the self--coupling are opposite: the $ZHH$ rate increases with $\kappa_\lambda$, as the diagram with the trilinear coupling interferes constructively with the others, while the $\nu\bar\nu HH$ rate decreases, the interference being destructive, so that the two channels are complementary and the combined precision is almost independent of the actual value of $\kappa_\lambda$. With 8 ab$^{-1}$ at 550 GeV, the LCF would measure $\kappa_\lambda$ with a precision of 11\% using the $ZHH\to Zb\bar bb\bar b$ and $ZHH\to Zb\bar bWW^*$ channels~\cite{LCF:2025,LCVision}, while CLIC at 3 TeV, with the $\nu\bar\nu HH$ channel and its differential distributions, would reach $[-8\%,+11\%]$~\cite{Roloff:2019crr}. The VBF process $e^+e^-\to\nu\bar\nu HH$ at high energies is also very sensitive to the quartic $HHWW$ coupling, $\kappa_{2V}$, which can be determined at the percent level at CLIC~\cite{Roloff:2019crr}. These precisions are much better than those of the HL--LHC, about 30\% on $\kappa_\lambda$ and 13\% on $\kappa_{2V}$ (\S\ref{sec:HLLHC-SM}), but the one on $\kappa_\lambda$ remains a factor of three to four above that of FCC--hh (\S\ref{sec:FCChh-SM}).

\underline{Heavy Higgs bosons}.

\begin{figure}[!h]
\vspace*{-2.7cm}
\begin{tabular}{ll}
\hspace*{-1.cm}
\begin{minipage}{8cm}
\centerline{\includegraphics[scale=0.75]{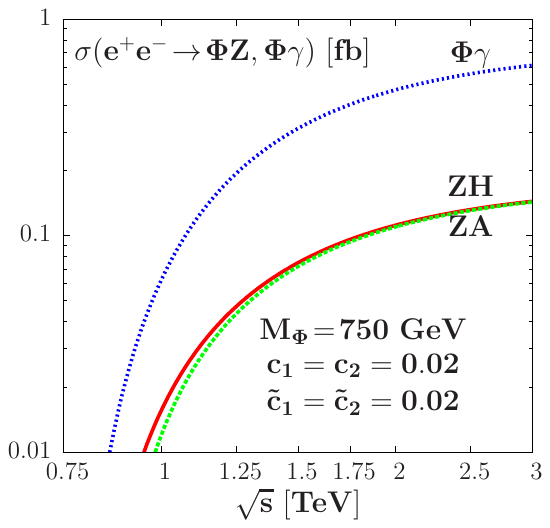} } 
\end{minipage}
& \hspace*{-.3cm} 
\begin{minipage}{8cm}
\centerline{\includegraphics[scale=0.75]{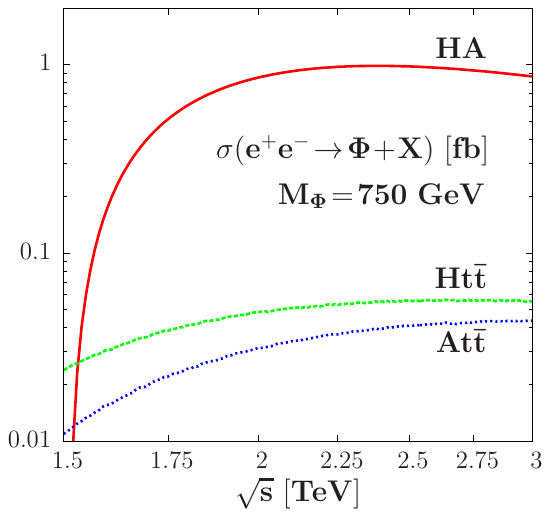} } 
\end{minipage}
\end{tabular}
\vspace*{-13cm}
\caption{Left: cross sections for the $e^+e^- \to \phi Z, \phi \gamma$ processes with $\phi=H,A$ as functions of $\sqrt s$ for masses $M_\phi=750$ GeV and loop--induced couplings to gauge bosons $c_1=c_2=\tilde c_1= \tilde c_2=0.02$ with $c_1= c_{BB}^\phi$ and $c_2= c_{WW}^\phi$. Right: the cross sections for $e^+e^- \to HA$ as a function of $\sqrt s$ in a 2HDM in the alignment limit, together with those for $e^+e^- \to t\bar tH$ and $t\bar tA$ for $\tan\beta=1$, assuming $M_A=750$ GeV and $M_H=770$ GeV; from Ref.~\cite{Djouadi:2016eyy}.} 
\label{Fig:ee-Phi-2HDM}
\vspace*{-2mm}
\end{figure}

The high--energy linear colliders also allow one to search for the heavier states of extended Higgs sectors. In the MSSM and 2HDMs in the alignment limit, the neutral $H$ and $A$ bosons are produced in pairs, $e^+e^-\to HA$, and the charged ones in $e^+e^-\to H^+H^-$, with cross sections that are not suppressed by mixing angles and are shown in the left panel of Fig.~\ref{Fig:ee-Phi-2HDM}; Higgs masses up to almost the beam energy $\frac12\sqrt s$ can be probed, i.e.\ up to 1.5 TeV at CLIC~\cite{Djouadi:1994mr,Tome2}. The neutral Higgs bosons decay into $t\bar t$, $b\bar b$ or $\tau\tau$ pairs and the charged ones into $tb$ and $\tau\nu$, final states that cannot be missed in the clean environment of $e^+e^-$ collisions; the same holds if the heavy Higgs bosons decay into charginos and neutralinos~\cite{Djouadi:1996pj}, since one of the Higgs particles should decay visibly into $t\bar t,b\bar b$ or $tb$ pairs. For lower masses and outside the alignment limit, the channels $e^+e^-\to HZ$, $H\nu\bar\nu$ and $hA$ are also accessible, as are the associated production processes $e^+e^-\to t\bar tH,t\bar tA$ for small $\tb$ values, whose cross sections are also displayed in Fig.~\ref{Fig:ee-Phi-2HDM}. 

A neutral scalar or pseudoscalar state $\phi$ without tree--level couplings to gauge bosons, such as the $A$ boson of 2HDMs or a singlet--like state coupled to new heavy fermions, can also be produced in association with a photon or a $Z$ boson through its loop--induced couplings, $e^+e^-\to\phi\gamma$ and $\phi Z$. These processes, which probe the $\phi Z\gamma,\phi\gamma\gamma$ and $\phi ZZ$ couplings, have small rates, as shown in the left panel of Fig.~\ref{Fig:ee-Phi-2HDM} for a 750 GeV state with effective couplings typical of loops of heavy vector--like fermions~\cite{Djouadi:2016eyy}. 

\begin{figure}[!h]
\vspace*{-2.5cm}
\centerline{\hspace*{-2cm} \includegraphics[scale=0.72]{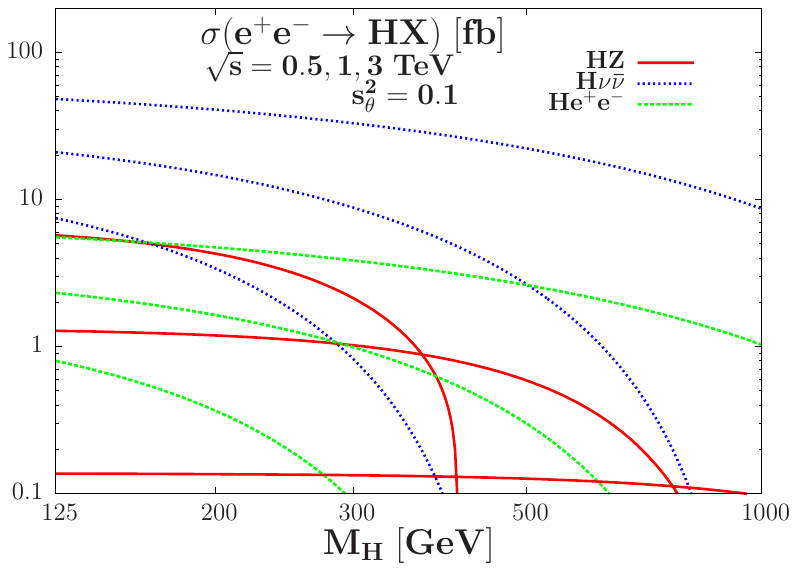} }
\vspace*{-12cm}
\caption{Cross sections for the production of a heavy CP--even Higgs boson $H$ mixing with the SM one, with $\sin^2\theta=0.1$, in the main channels in $e^+ e^-$ collisions as a function of $M_H$ at the c.m.\ energies $\sqrt s=0.5, 1$ and 3 TeV.} 
\label{Hmix-prosps}
\vspace*{2mm}
\end{figure}

A heavy singlet--like scalar mixing with the Higgs doublet, with all its couplings to SM particles reduced by the mixing angle, is instead produced in the same processes as the SM Higgs boson: its cross sections at $\sqrt s=0.5$, 1 and 3 TeV are shown in Fig.~\ref{Hmix-prosps} for $\sin^2\theta=0.1$. Masses up to almost the c.m.\ energy can be probed in the $WW$ fusion channel, and, in Higgs--strahlung, the recoil technique allows one to detect the state independently of its decays, even if it decays invisibly.

\subsubsection{The photon collider option}\vspace*{-2mm}
\label{sec:ee-gamgam}

\begin{figure}[!h]
\vspace*{-3mm}
\centering
\includegraphics[width=0.85\textwidth]{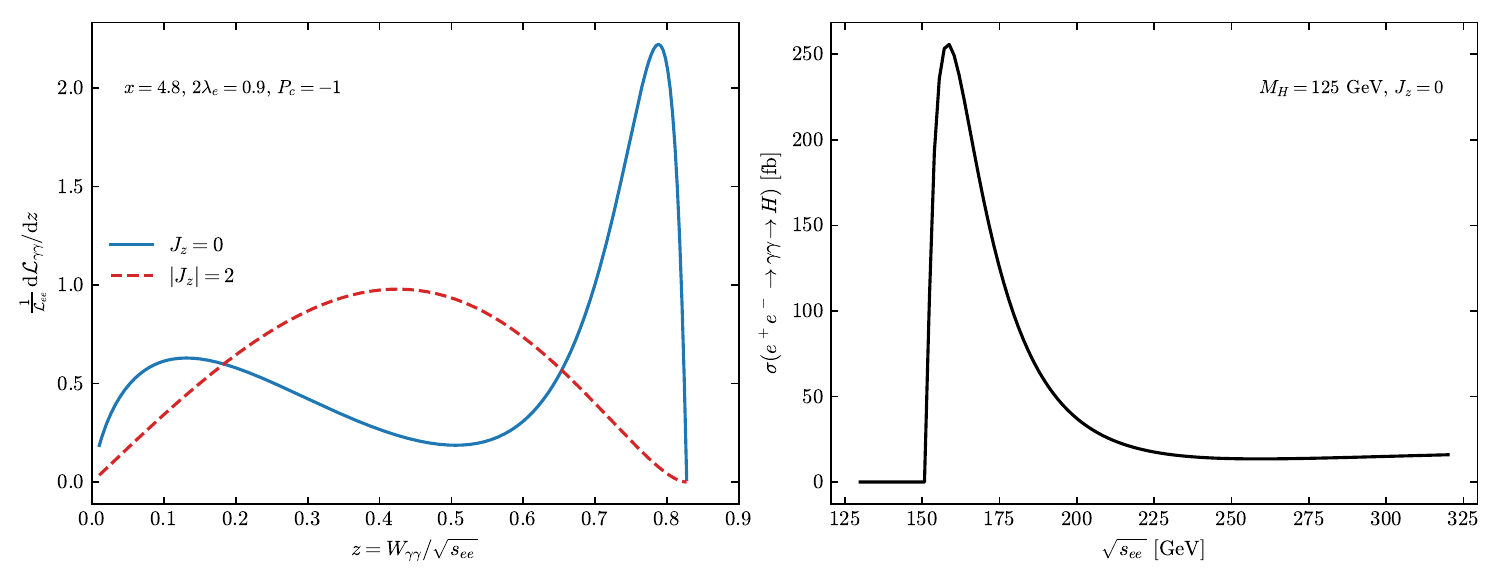}
\vspace*{-3mm}
\caption{Left: the normalized $\gamma\gamma$ luminosity in the $J_z=0$ and $|J_z|=2$ states as a function of $z=W_{\gamma\gamma}/\sqrt{s_{ee}}$ for $x=4.8$, $2\lambda_e=0.9$ and $P_c=-1$, obtained from eq.~(\ref{eq:compton}). Right: the cross section $\sigma(e^+e^-\to \gamma\gamma\to H)$ for the SM Higgs as a function of the parent  collider energy, normalized to the $e^+e^-$ luminosity and for a unit conversion coefficient.}
\label{fig:gamgam}
\vspace*{-3mm}
\end{figure}

Linear colliders can be turned into high--energy $\gamma\gamma$ colliders by Compton back--scattering of laser photons off the electron beams~\cite{Ginzburg:1982yr,Badelek:2001xb}. The back--scattered photons carry a large fraction of the energy of the $e^\pm$ beams, and their energy spectrum and polarization depend on the helicities $\lambda_e$ of the electrons and $P_c$ of the laser photons and on the parameter $x=4E_b\omega_0/m_e^2$, where $\omega_0$ is the laser energy; $x=4.8$ is the maximal value that avoids $e^+e^-$ pair creation in the conversion region. The photon spectrum is given by~\cite{Ginzburg:1982yr}
\beq
f(y)=\frac{1}{\sigma_c}\frac{{\rm d}\sigma_c}{{\rm d}y}\propto \frac{1}{1-y}+1-y-4r(1-r)-2\lambda_eP_c\,r x(2r-1)(2-y) \, , \quad r=\frac{y}{x(1-y)} \, ,
\label{eq:compton}
\eeq
where $y=\omega/E_b\leq x/(1+x)\approx 0.83$ is the fraction of the beam energy carried by the photon. For $2\lambda_eP_c=-1$, the spectrum peaks at large $y$, where the photons are highly circularly polarized with the helicity of the parent electron. Choosing the same helicities for the two electron beams thus produces photon pairs mostly in the $J_z=0$ state, which favors the production of spin--zero resonances and suppresses the $\gamma\gamma\to b\bar b$ background whose $J_z=0$ amplitude is proportional to $m_b$. The resulting $\gamma\gamma$ luminosity is shown in the left panel of Fig.~\ref{fig:gamgam} as a function of the reduced invariant mass $z=W_{\gamma\gamma}/\sqrt{s_{ee}}$: the $J_z=0$ component has a sharp peak at $z\approx0.8$.

A neutral $\Phi$ boson  is produced as an $s$--channel resonance, with the partonic cross section
\begin{eqnarray}
\hat {\sigma} (\gamma\gamma\to\Phi\to X) = 8 \pi {\frac{\Gamma (\Phi \rightarrow \gamma \gamma) \, \Gamma (\Phi \rightarrow X)}{(\hat s - M_{\Phi}^{2})^{2} + M_{\Phi}^{2} \Gamma_{\Phi}^{2}}} (1 + \lambda_{1} \lambda_{2}) \, ,
\label{gmgmcsec}
\end{eqnarray}
where $\lambda_{1,2}$ are the photon helicities, the factor $(1+\lambda_1\lambda_2)$ projecting out the $J_z=0$ component. In the narrow width approximation, the total cross section is then
\beq
\sigma(e^+e^-\to\gamma\gamma\to\Phi) = \frac{8\pi^2\,\Gamma(\Phi\to\gamma\gamma)}{M_\Phi^3}\; \tau \frac{{\rm d}{\cal L}_{\gamma\gamma}}{{\rm d}\tau}\bigg|_{\tau=M_\Phi^2/s_{ee}} (1+\langle \lambda_1\lambda_2\rangle) \, ,
\eeq
with ${\cal L}_{\gamma\gamma}$ normalized to the $e^+e^-$ luminosity. For the SM Higgs  with $\Gamma(H\to\gamma\gamma)\approx 9.3$ keV, it is shown in Fig.~\ref{fig:gamgam} (right) as a function of $\sqrt{s_{ee}}$: it reaches about 250 fb for $\sqrt{s_{ee}}\approx 160$ GeV, times the square of the conversion coefficient which is typically 0.6--0.7. A photon collider based on a parent $e^-e^-$ collider with $\sqrt s \!=\! ;$160 GeV would thus be a dedicated Higgs factory, with tens of thousands of Higgs bosons per year, and with no need of positrons~\cite{LCVision}.

The main interest of the $\gamma\gamma$ option for the SM--like Higgs boson is the measurement of the $H\gamma\gamma$ coupling, which is sensitive to all charged particles that acquire their mass from the Higgs mechanism. The product $\Gamma(H\to\gamma\gamma)\times{\rm BR}(H\to b\bar b)$ can be measured with a precision of about 2\% in the $b\bar b$ channel~\cite{Badelek:2001xb,Djouadi:2007ik}; combined with the branching ratio BR$(H\to b\bar b)$ measured at the $e^+e^-$ collider, it gives the absolute partial width $\Gamma(H\to\gamma\gamma)$ and, with BR$(H\to\gamma\gamma)$, the total Higgs width, $\Gamma_H=\Gamma(H\to\gamma\gamma)/{\rm BR}(H\to\gamma\gamma)$, independently of the $HZZ$ coupling. The CP properties can be probed through the dependence of the cross section on the linear polarization of the photons, which projects out the CP--even (parallel polarizations) or the CP--odd (perpendicular) component. At higher energies, $\gamma\gamma\to HH$ gives access to the trilinear coupling~\cite{LCVision}.

\begin{figure}[!h]
\vspace*{-2.5cm}
\centerline{\hspace*{-1cm}
\includegraphics[scale=0.67]{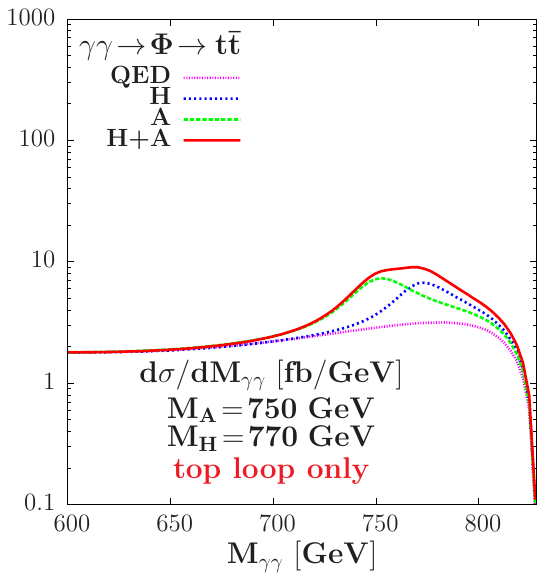}\hspace*{-7cm}
\includegraphics[scale=0.67]{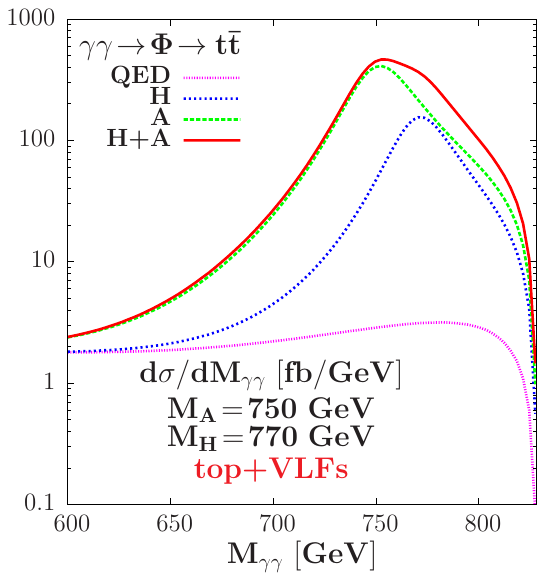}
 }
\vspace*{-11.3cm}
\caption{Invariant mass distribution ${\rm d\sigma/d}M_{\gamma \gamma}$ in fb/GeV for the process $\gamma\gamma \to t\bar t$ in the photon mode of a linear $e^+e^-$ collider: shown are the continuum QED contribution, the contributions of the $s$--channel exchanges of the $H$ and $A$ states, and the full contributions QED+$H$+$A$, for $M_A\!=\!750\;$GeV, $M_H\!=\!770\;$ GeV and $\tan\beta\!=\!1$ for top loops only (left) and with the contribution of VLFs with a mass of 375 GeV; from Ref.~\cite{Djouadi:2016eyy}.} 
\label{Fig:gg-tt}
\vspace*{-5mm}
\end{figure}

For heavy Higgs bosons, the $\gamma\gamma$ collider allows single production of the $H$ and $A$ states with masses up to about 80\% of the $e^+e^-$ energy, i.e.\ beyond the pair production threshold $\frac12\sqrt s$ of $e^+e^-\to HA$; this is important in the MSSM ``wedge'' region at intermediate $\tb$, where the LHC is less sensitive. As the $\Phi\gamma\gamma$ couplings are induced by loops of charged particles, the measurement of the production rates also probes new heavy particles. For heavy states decaying into top quarks, the interference of the $\gamma\gamma\to H,A\to t\bar t$ signals with the QED background is important and can lead to peak--dip structures, as shown in Fig.~\ref{Fig:gg-tt} for the case of $H$ and $A$ bosons with masses of about 750 GeV and $\tb=1$~\cite{Djouadi:2016eyy}.

\clearpage
\subsubsection{The muon collider}
\label{sec:ee-muon}

Muons radiate much less than electrons, and a circular muon collider can reach multi--TeV energies in a compact ring~\cite{MuonCollider}. At $\sqrt s=M_H$, the $s$--channel production $\mu^+\mu^-\to H$, whose cross section is enhanced by $(m_\mu/m_e)^2\approx 4\times 10^4$ compared to $e^+e^-\to H$, would allow one to scan the Higgs line shape and measure the total width directly, $\Gamma_H\approx 4$ MeV, provided the beam energy spread can be reduced to the level of a few MeV, i.e.\ $3\times10^{-5}$~\cite{Barger:1996jm}. In 2HDMs, the nearly degenerate $H/A$ states could be resolved in the same way. This option is, however, very demanding in terms of luminosity and is not part of the current studies.

The current design focuses on a 10 TeV collider with an integrated luminosity of 10 ab$^{-1}$, preceded by a 3 TeV stage~\cite{MuonCollider}. At these energies, the vector boson fusion processes dominate, as shown for a mixed Higgs in Fig.~\ref{Hmix-prosps}, and about $10^7$ Higgs bosons would be produced in $\mu^+\mu^-\to\nu\bar\nu H$, allowing measurements of the Higgs couplings at the per--mille level for those to gauge bosons and $b$ quarks, comparable to or better than those of FCC--ee, but without the model--independent determination of the width through the recoil method. With a cross section of about 3 fb at 10 TeV, the $\mu^+\mu^-\to\nu\bar\nu HH$ process gives about $3\times 10^4$ Higgs pairs and a precision on $\kappa_\lambda$ of about 4\%, close to that of FCC--hh~\cite{MuonCollider,BriefingBook}; the triple Higgs production process could even give a first handle on the quartic coupling. 

\begin{figure}[!h]
\vspace*{-2mm}
\centerline{
\includegraphics[width=0.46\textwidth]{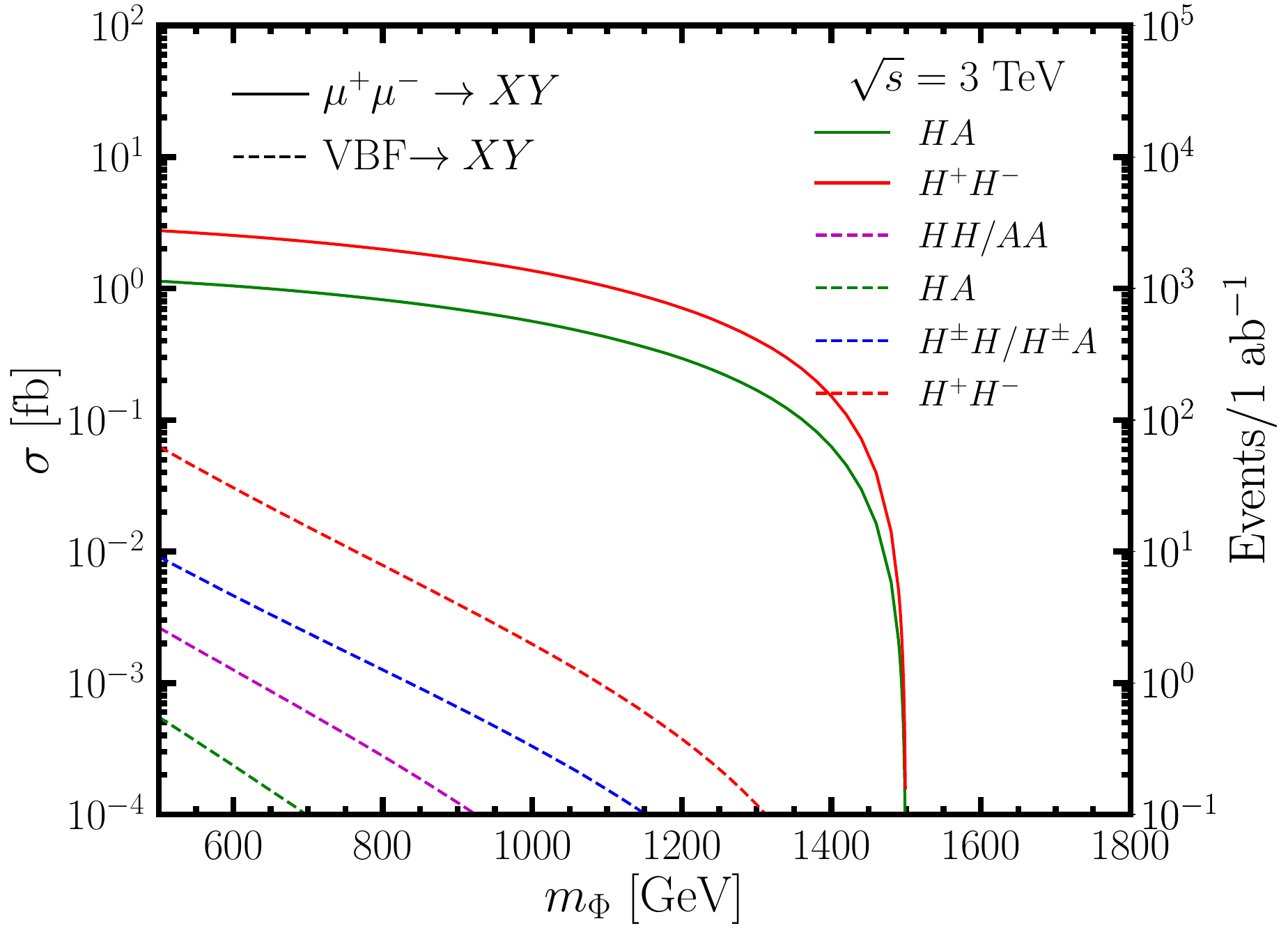}\hspace*{2mm}
\includegraphics[width=0.46\textwidth]{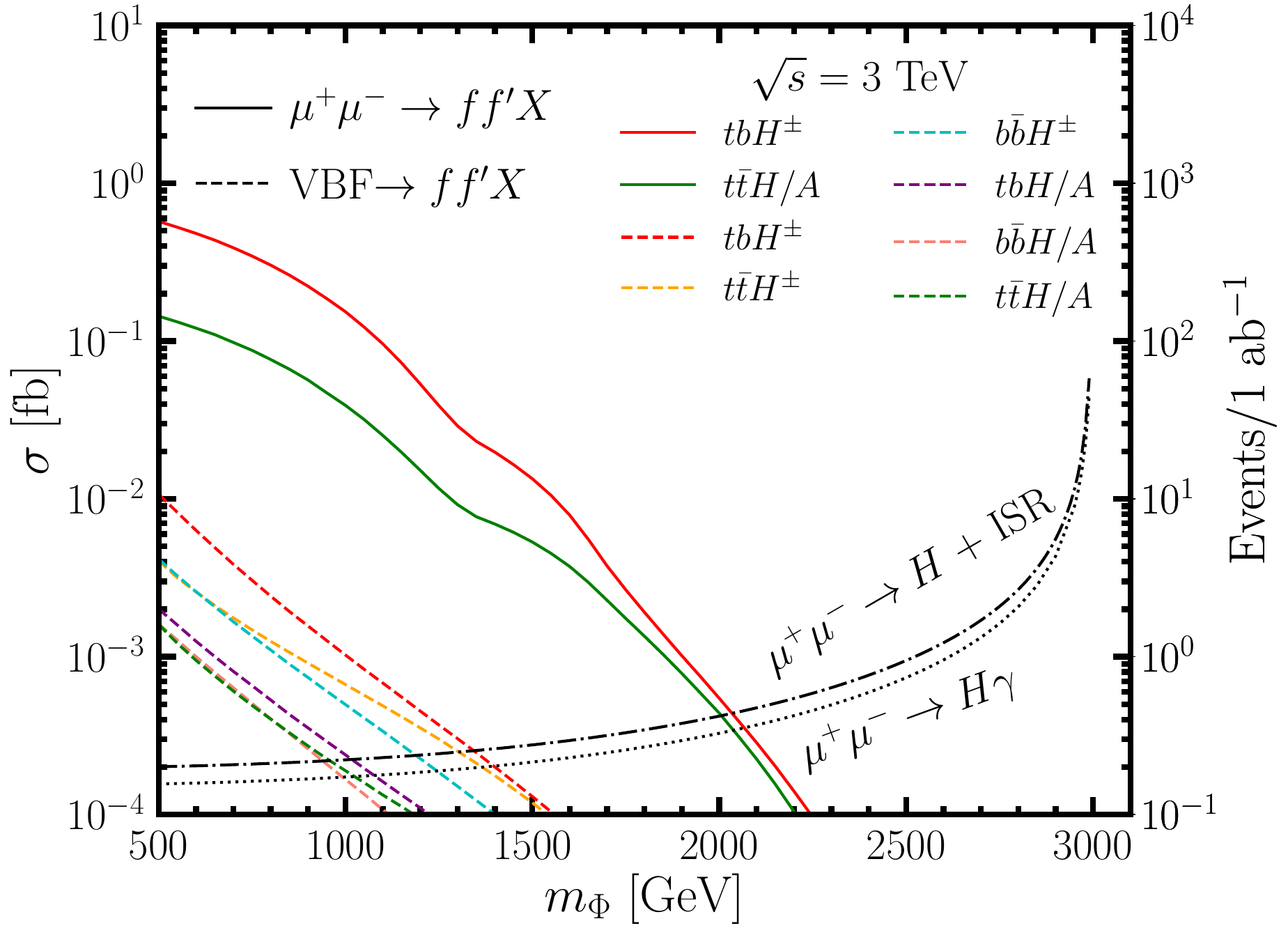}
}
\vspace*{-2mm}
\caption{Production cross sections of the heavy 2HDM Higgs bosons at a 3 TeV muon collider for $\tb=1$ in the alignment limit: pair production (left) and single production with heavy fermions or by radiative return (right); from Ref.~\cite{Accettura:2023ked}.}
\label{fig:MuC-heavyH}
\vspace*{-3mm}
\end{figure}

\underline{Heavy Higgs bosons}. The heavy $H,A$ and $H^\pm$ states of the MSSM or of a 2HDM can be pair produced in $\mu^+\mu^-\to HA, H^+H^-$ through $s$--channel $\gamma/Z$ exchange up to masses close to $\sqrt s/2$, i.e.\ about 5 TeV at the 10 TeV machine, with rates that do not depend on $\tb$ in the alignment limit~\cite{Accettura:2023ked,MuonCollider,Han:2021udl}. This is illustrated for the 3 TeV stage in the left panel of Fig.~\ref{fig:MuC-heavyH}: the annihilation processes, with cross sections of a few fb, dominate above $M_\Phi\approx500$ GeV, while vector boson fusion takes over at lower masses, and a reach up to the kinematical threshold is generically possible with 1 ab$^{-1}$. Single production in association with heavy fermions, $\mu^+\mu^-\to t\bar bH^-, t\bar tH/A$, shown in the right panel, extends the reach above this threshold at small or large $\tb$, where the Yukawa couplings are enhanced.

A feature unique to the muon collider is that the couplings of the heavy neutral Higgs bosons to muons are enhanced by $\tb$ in the MSSM and in Type II and lepton--specific 2HDMs, allowing for their $s$--channel production $\mu^+\mu^-\to H/A$. On the resonance, the cross section is $\sigma_{\rm peak}=(4\pi/M_\Phi^2)\,{\rm BR}(\Phi\to\mu\mu)\,{\rm BR}(\Phi\to X)$; for $M_A=3$ TeV and $\tb=30$, one has ${\rm BR}(\Phi\to\mu\mu)\approx m_\mu^2/(3\bar m_b^2+m_\tau^2)\approx 5\times10^{-4}$ and thus $\sigma_{\rm peak}\approx 0.2$ pb before ISR, i.e.\ about $10^5$ events per ab$^{-1}$. This requires, however, that the c.m.\ energy is tuned to the resonance mass, which has to be known in advance. If $M_\Phi<\sqrt s$, the radiative return process $\mu^+\mu^-\to\gamma H/A$, in which an initial state photon brings the effective energy down to the resonance, does not need this knowledge; it involves the same $\tb$--enhanced coupling and its cross section rises steeply as $M_\Phi$ approaches $\sqrt s$, as can be seen in the right panel of Fig.~\ref{fig:MuC-heavyH} for $\tb=1$, the rates being larger by a factor $\tan^2\!\beta$ at high $\tb$. The recoiling monochromatic photon gives the Higgs mass, and the process extends the reach for the neutral states up to masses close to the c.m.\ energy, in particular in the lepton--specific 2HDM at very large $\tb$~\cite{Chakrabarty:2014pja,Han:2021udl}.

\begin{figure}[!h]
\vspace*{-3mm}
\centerline{
\includegraphics[width=0.45\textwidth]{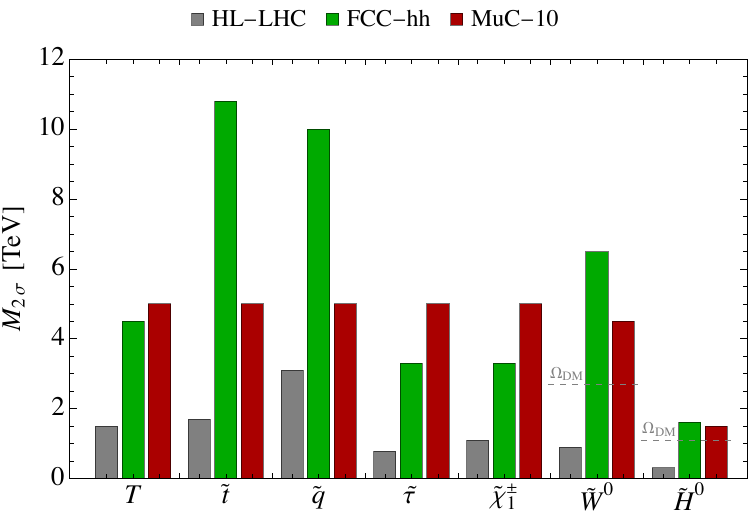}
\includegraphics[width=0.45\textwidth]{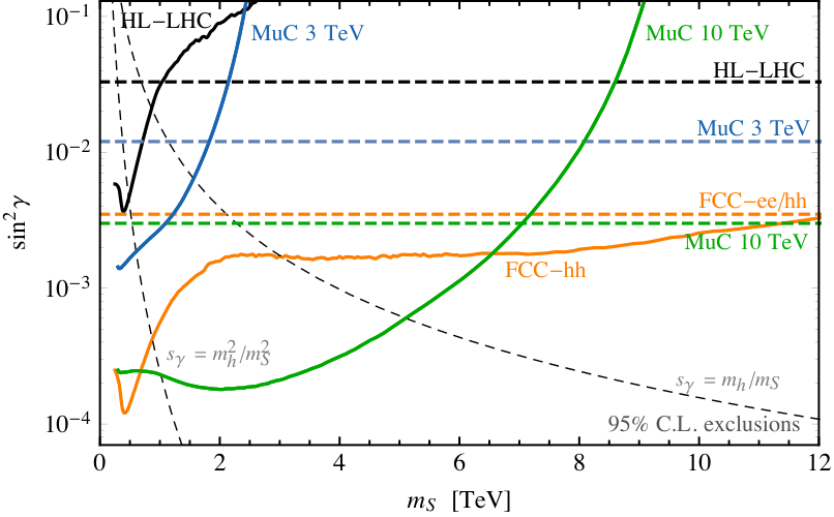}
}
\vspace*{-3mm}
\caption{Left: the mass reach for several beyond the SM particles in electroweak pair production processes 
at a 10 TeV muon collider with a comparison with HL-LHC and FCC-hh.  Right: exclusion contour at the same colliders and energies for a scalar Higgs singlet with a mass $M_S$ mixed with the SM Higgs with a strength $\sin \gamma$; from Ref.~\cite{MuonCollider}.}
\label{fig:MuC}
\vspace*{-3mm}
\end{figure}

\underline{Other new particles}. More generally, the reach of the muon collider for new electroweak particles is comparable to that of FCC--hh (to be discussed later). This is exemplified in the left panel of Fig.~\ref{fig:MuC}, for the pair production of sleptons, squarks, charginos and neutralinos, or vector--like $T$ quarks at a 10 TeV machine: it is much higher than at the HL--LHC and comparable to that of FCC--hh. The right panel of the figure shows the reach for a singlet--like Higgs state produced in $WW$ fusion, $\mu^+\mu^-\to\nu\bar\nu H_S$, whose cross section decreases only slowly with the mass, even for rather small $g_{H_SVV}$ couplings: the mass reach can then be superior to that of FCC--hh.

Finally, as for an $e^+e^-$ collider at the $Z$ pole, a muon collider running at $\sqrt s\approx M_{Z'}$ would produce a new neutral gauge boson as an $s$--channel resonance with an enormous rate. For a $Z'$ with SM--like couplings, $\sigma_{\rm peak}=(12\pi/M_{Z'}^2)\,{\rm BR}(Z'\to\mu\mu)\,{\rm BR}(Z'\to X)$ is about 4 pb for $M_{Z'}=10$ TeV, two orders of magnitude above the continuum $\mu^+\mu^-\to f\bar f$ rate. If the $Z'$ couples to the Higgs doublets, its decays into $Zh$, $HA$ and $H^+H^-$, with branching ratios of a few percent, see \S\ref{sec:FCChh-HeavyToHiggs}, would then produce the Higgs bosons at rates orders of magnitude larger than direct production, $\mu^+\mu^-\to Zh,HA$ having cross sections of order 0.1 fb at 10 TeV. As the LHC already excludes such states up to about 5 TeV, this requires the $Z'$ mass to be known beforehand, e.g.\ from the FCC--hh. Off the resonance, the interference of the $Z'$ with the $\gamma$ and $Z$ exchanges in $\mu^+\mu^-\to f\bar f$ probes $Z'$ masses well above $\sqrt s$, as discussed for $e^+e^-$ colliders in Ref.~\cite{Djouadi:1991sx}, with a reach much higher than that of the HL--LHC~\cite{Korshynska:2024suh}.

Thus, the muon collider combines the precision of a lepton collider with an energy reach comparable to that of FCC-hh, but it requires a major R\&D effort~\cite{MuonCollider}.

\clearpage

\subsection{Future hadron colliders}
\label{sec:FCChh}

A significant increase of the c.m.\ energy of hadron collisions is the only way to explore directly the next energy frontier, and it is also, as will be seen, a powerful tool for precision Higgs physics. An upgrade of the LHC to an energy about two times higher has been discussed for a long time: detailed studies of a $\sqrt s=33$ TeV collider were performed in the early 2000s~\cite{Baur:2002ka}, and the high--energy LHC (HE--LHC), with 16 T magnets in the LHC tunnel allowing for $\sqrt s=27$ TeV and 15 ab$^{-1}$ of data, was studied in detail for the previous update of the European Strategy~\cite{CepedaHLLHC}. This option has been abandoned, and the projects for the post--LHC hadron collider are now the FCC--hh at CERN and the SPPC in China. 

The FCC--hh was originally designed for $\sqrt s=100$ TeV in a tunnel of almost 100 km, with a peak luminosity of $5\times 10^{34}$ cm$^{-2}$s$^{-1}$ in a first phase and up to $3\times 10^{35}$ cm$^{-2}$s$^{-1}$ in a second one, corresponding to an integrated luminosity of the order of 20 ab$^{-1}$ per experiment over 25 years of operation~\cite{FCC:2018vvp}. Its physics potential was assessed in detail in a series of reports, in particular on Higgs and EWSB~\cite{Contino:2016spe} and on beyond the SM phenomena~\cite{Golling:2016gvc}, collected in a CERN Yellow Report~\cite{Mangano:2017tke}, which served as input to the FCC conceptual design report~\cite{FCC:2018byv,FCC:2018vvp}. In the new baseline of the FCC feasibility study, a c.m. energy of  $\sqrt s=84$--85 TeV can be reached  in a 90.7 km tunnel, with a peak luminosity similar to the previous estimate;  the average pile--up is about 600 interactions per bunch crossing~\cite{FCCFSR,FCChh:ESPPU}. The integrated luminosity is 20 ab$^{-1}$ per experiment, and the physics studies assume a total of 30 ab$^{-1}$ to account for the combination of the two.
 Options which could restore $\sqrt s\approx 100$ TeV or reach higher energies are being studied~\cite{FCChh:ESPPU}. In China, the SPPC would be installed in the tunnel of the CEPC, after the operation of the $e^+e^-$ machine, with an energy of the order of 75 TeV in a first stage, possibly increased later~\cite{Tang:2015qga,CEPC-SPPCStudyGroup:2015csa}. 

Most of the phenomenological studies on which this section is based have been performed for $\sqrt s=100$ TeV. For the Higgs precision measurements, the change of the energy from 100 to 84 TeV has only a minor impact, at the level of 10\% on the expected accuracies, while the mass reach for heavy new particles scales approximately with the c.m.\ energy, i.e.\ it is reduced by about 15\%~\cite{FCChh:ESPPU}. In the following, we will thus often quote the 100 TeV results, keeping in mind these small differences. We first discuss the SM--like Higgs boson, following the lines of \S\ref{sec:1.4} and \S\ref{sec:HLLHC}, and then the heavier Higgs states of the extensions discussed in chapters~2 and 3, mostly relying on our study of Ref.~\cite{Baglio:2015wcg}.

\subsubsection{The SM--like Higgs boson at FCC--hh}
\label{sec:FCChh-SM}

\underline{Higgs production at very high energies}.

\begin{figure}[!h]
\centering
\begin{minipage}[c]{0.5\textwidth}\centering\includegraphics[width=\textwidth]{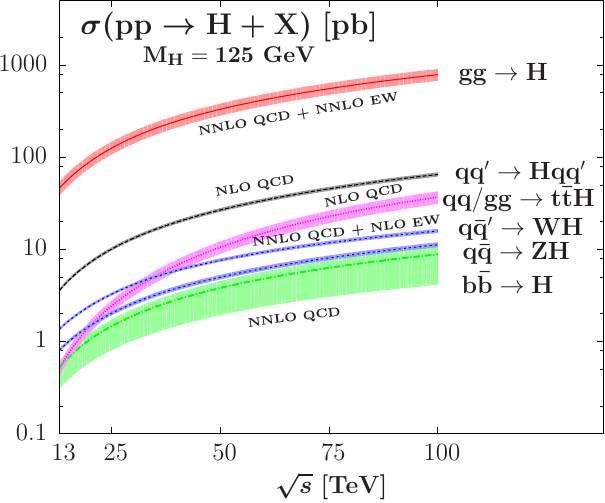}\end{minipage}\hfill
\begin{minipage}[c]{0.5\textwidth}\centering\includegraphics[width=\textwidth]{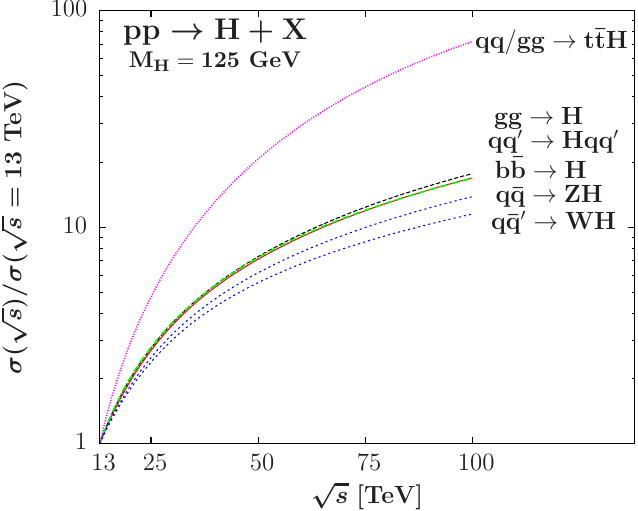}\end{minipage}
\vspace*{-1mm}
\caption{Left: the total cross sections for SM Higgs production in the main channels at a proton--proton collider as a function of the c.m.\ energy for $M_H=125$ GeV: gluon fusion, VBF, Higgs--strahlung, associated production with a top quark pair and $b\bar b$ fusion, with the theoretical uncertainties shown as bands. Right: the same cross sections normalized to their values at $\sqrt s=13$ TeV. The MSTW2008 PDFs are used; from Ref.~\cite{Baglio:2015wcg}.}
\label{fig:FCChh-xsH}
\vspace*{-1mm}
\end{figure}

The cross sections for single production of the SM Higgs boson in the main channels, gluon fusion, vector boson fusion, Higgs--strahlung $q\bar q \to WH,ZH$, associated production with top quark pairs and $b\bar b\to H$, are shown in the left panel of Fig.~\ref{fig:FCChh-xsH} as a function of the c.m.\ energy from 13 to 100 TeV~\cite{Baglio:2015wcg}. They include the higher--order QCD and electroweak corrections discussed in chapter~1 (mostly at NNLO in QCD) and the bands represent the theoretical uncertainties from scale variations and PDF+$\alpha_s$, which remain at the level of 5--15\%, comparable to those at the LHC. The right panel shows the cross sections normalized to their values at $\sqrt s=13$ TeV. At 100 TeV, the gluon and vector boson fusion rates increase by a factor of 17--18 and the Higgs--strahlung ones by a factor of 12--14, while the $t\bar tH$ cross section increases by a factor of about 70, as a result of the opening of phase space for a heavy final state. Above $\sqrt s\approx 30$ TeV, $t\bar tH$ production becomes the third most important channel, after gluon and vector boson fusion. The numerical values at $\sqrt s=14$ and 100 TeV are given in Table~\ref{tab:FCChh-xs}; the gluon fusion cross section obtained with more recent N$^3$LO predictions and PDF sets is about 800 pb at 100 TeV~\cite{Contino:2016spe}. 

The subleading channels also become accessible. The associated production with a single top quark, $qb\to tHq'$, has a LO cross section of about 3.5 pb at 100 TeV, a factor of about 50 larger than at 14 TeV, and is particularly sensitive to the relative sign of the $Htt$ and $HWW$ couplings, while the production in association with gauge boson pairs, $pp\to HW^+W^-, HWZ, HZZ$, reaches 160, 64 and 37 fb, respectively, at LO~\cite{Baglio:2015wcg}. 

At FCC--hh, about $2\times 10^{10}$ Higgs bosons would thus be produced with 30 ab$^{-1}$, i.e.\ some 50 times more than at the HL--LHC. Equally important is the very large number of Higgs bosons produced at large transverse momenta, with millions of events with $p_T^H\gsim 500$ GeV, where the backgrounds are reduced, the decay products are well separated from the pile--up and many systematic uncertainties are under better control; at very high $p_T^H$, the gluon fusion, $t\bar tH$ and VBF channels have comparable rates~\cite{Contino:2016spe,CepedaHLLHC}.

\begin{table}[!h]
\centering
\renewcommand{\arraystretch}{1.35}
{\small
\begin{tabular}{|l|ccc||l|ccc|}\hline
single $H$ & $\sigma_{14}$ [pb] & $\sigma_{100}$ [pb] & $\sigma_{100}/\sigma_{14}$ & $HH$, $HHH$ & $\sigma_{14}$ [fb] & $\sigma_{100}$ [fb] & $\sigma_{100}/\sigma_{14}$ \\ \hline
$gg\to H$       & 52.4  & 789   & 15 & $gg\to HH$          & 41.1  & 1671  & 41 \\
$qq\to Hqq$     & 4.12  & 64.5  & 16 & $qq\to HHqq$        & 2.01  & 79.6  & 40 \\
$q\bar q\to WH$ & 1.52  & 15.9  & 10 & $q\bar q\to WHH$    & 0.57  & 8.00  & 14 \\
$q\bar q\to ZH$ & 0.904 & 11.3  & 12 & $q\bar q\to ZHH$    & 0.42  & 8.27  & 20 \\
$pp\to t\bar tH$& 0.623 & 37.0  & 59 & $pp\to t\bar tHH$   & 0.95  & 79.9  & 84 \\
$b\bar b\to H$  & 0.598 & 8.91  & 15 & $gg\to HHH$ (LO)    & 0.040 & 3     & 75 \\ \hline
\end{tabular}}
\caption{The cross sections for single (in pb), double and triple (in fb) production of the SM Higgs boson with $M_H=125$ GeV in the main channels at $pp$ colliders with $\sqrt s=14$ and 100 TeV, and their ratios. The theoretical uncertainties are given in Ref.~\cite{Baglio:2015wcg}, from which the numbers are taken; for $gg\to HH$, the more recent predictions including the full top--quark mass dependence are lower by about 10\% at 14 TeV, and by more at higher energies.}
\label{tab:FCChh-xs}
\vspace*{-3mm}
\end{table}

\noindent \underline{Determination of the Higgs couplings}.

In spite of these huge samples, extrapolating the precision of the LHC measurements to FCC--hh is not straightforward: the pile--up of several hundred interactions per crossing and the limited precision of the theoretical predictions, which would require calculations beyond three loops, could become limiting factors~\cite{FCC:2018vvp}. The strategy adopted in the FCC studies has therefore been to concentrate on observables in which most theoretical and experimental systematic uncertainties cancel~\cite{FCC:2018byv,FCChh:ESPPU}: ratios of production rates of different final states reconstructed in similar fiducial regions, for instance at $p_T^H$ values of a few hundred GeV where the statistics are still large and the backgrounds and pile--up effects are reduced. In such ratios, the uncertainties from the luminosity, the PDFs and the production cross sections cancel, while those related to the identification of photons and leptons are largely common, and one directly accesses ratios of branching ratios and thus of couplings, as was advocated some time ago for the LHC~\cite{Djouadi:2012rh}. The absolute values of the couplings are then obtained by normalizing to a branching ratio measured very precisely at FCC--ee, e.g.\ that of $H\to ZZ^*\to 4\ell$. This is an illustration of the complementarity between the two stages of the FCC program: FCC--ee measures precisely the large couplings and the total width, while FCC--hh gives access to the small ones that the limited statistics of $e^+e^-$ colliders can determine only at the several percent level.

This approach leads to a precision well below the percent level for the couplings to photons, $Z\gamma$ and muons, as indicated in Table~\ref{tab:FCChh-prec}~\cite{FCChh:ESPPU}. For instance, in the $H\to\mu^+\mu^-$ case, a two--dimensional fit to the dimuon invariant mass and transverse momentum distributions, combined with the analogous $H\to 4\mu$ analysis, gives the ratio ${\rm BR}(H\to\mu\mu)/{\rm BR}(H\to 4\mu)$ with an accuracy of 1.3\% at 84 TeV, which translates into a precision of 0.7\% on the muon Yukawa coupling~\cite{Stapf:2025rare}. Compared with the HL--LHC, where these couplings are measured with a precision of 2--7\% (see \S\ref{sec:HLLHC-SM}), the improvement is close to an order of magnitude. Similar ratios such as $WH/WZ$ with $H\to\gamma\gamma$ and $Z\to ee$, or $VH/VZ$ with $H,Z\to\tau\tau$ or $b\bar b$, would allow measurements of the couplings to $W$ bosons, $\tau$ leptons and $b$ quarks at a precision better than 1\%, at least statistically~\cite{FCChh:ESPPU}. A new handle on the absolute $HWW$ coupling is given by the ratio of the rates for VBF Higgs production with $H\to WW$ and for the vector boson scattering process $pp\to WWjj$, which is proportional to $\kappa_W^4/\Gamma_H$ and can be measured with a precision of 2\%~\cite{Lipeles:2025}.

The top quark Yukawa coupling, which is measured only indirectly or with modest precision at $e^+e^-$ colliders below 500 GeV, is a major target. In the CDR, it was shown that the ratio of the $t\bar tH$ and $t\bar tZ$ cross sections with $H,Z\to b\bar b$, combined with the precise measurement of the $t\bar tZ$ coupling at FCC--ee, gives the top Yukawa coupling with a precision of about 1\%~\cite{FCC:2018byv}. A new study of the clean $t\bar tH$ channel with $H\to\gamma\gamma$ obtains a precision of 0.9--1.2\% on $\kappa_t$ depending on the systematic uncertainties, the statistical uncertainty being only 0.2\%~\cite{Mazzeo:2025}. Finally, the charm Yukawa coupling, which is at the edge of the HL--LHC sensitivity, will be measured precisely at FCC--ee, while FCC--hh could constrain some of the light--quark Yukawa couplings through exclusive decays and the $p_T^H$ distributions.

\begin{table}[!h]
\centering
\renewcommand{\arraystretch}{1.25}
{\footnotesize
\setlength{\tabcolsep}{4pt}
\begin{tabular}{|l|c|c|c|l|}\hline
 & HL--LHC & FCC--hh, 84 TeV & FCC--hh, 100 TeV & remarks \\ \hline
$\Delta g_{H\gamma\gamma}/g_{H\gamma\gamma}$ & $\approx 2\%$ & 0.42\% & 0.40\% & with FCC--ee \\
$\Delta g_{HZ\gamma}/g_{HZ\gamma}$ & $\approx 7\%$ & 0.96\% & 0.88\% & with FCC--ee \\
$\Delta g_{H\mu\mu}/g_{H\mu\mu}$ & $\approx 3\%$ & 0.68\% & 0.64\% & with FCC--ee \\
$\Delta \kappa_t$ & $\approx 3\%$ & 0.9--1.2\% & $\approx 1\%$ & $t\bar tH(\gamma\gamma)$, $t\bar tH/t\bar tZ$ \\
$\Delta(\kappa_W^4/\Gamma_H)$ & -- & 2\% & -- & VBF $H\to WW$ / VBS $WW$ \\
$\Delta \kappa_\lambda$ & $\approx 30\%$ & 3.5\% (stat), 4.6--5.2\% & 2.8\% (stat), 4.0--4.6\% & $HH\to b\bar b\gamma\gamma$ only \\
BR$(H\to {\rm inv})$ & $<2.5\%$ & -- & $\lsim 2.5\times 10^{-4}$ & 95\%CL \\ \hline
\end{tabular}}
\caption{Projected precision on some of the Higgs couplings and on the invisible branching ratio at FCC--hh with $30$ ab$^{-1}$ at $\sqrt s=84$ TeV (new baseline) and at 100 TeV (CDR baseline)~\cite{FCC:2018byv,FCChh:ESPPU,Taliercio:2025}; the couplings $g_{H\gamma\gamma}, g_{HZ\gamma}, g_{H\mu\mu}$ are obtained from ratios of branching ratios normalized to ${\rm BR}(H\to ZZ^*\to 4\ell)$ measured at FCC--ee. They are compared with the approximate HL--LHC projections of \S\ref{sec:HLLHC}. For $\kappa_\lambda$, the ranges correspond to different assumptions on the systematic uncertainties.
}
\label{tab:FCChh-prec}
\vspace*{-3mm}
\end{table}

\noindent \underline{The total width and invisible Higgs decays}.

As at the LHC, the total Higgs width cannot be measured directly at FCC--hh, and the model--independent determination, with a precision of about 1\%, will be provided by FCC--ee through the recoil mass technique; see \S\ref{sec:FCCee}. FCC--hh can nevertheless contribute, with the off--shell to on--shell ratio in $gg\to H^{(*)}\to ZZ$, which benefits from the large statistics at high invariant masses, and with the ratio of VBF Higgs to $WW$ scattering rates mentioned above, which constrains $\kappa_W^4/\Gamma_H$. The search for invisible Higgs decays, on the other hand, profits enormously from the large number of Higgs bosons produced at high $p_T^H$ and recoiling against a jet or a $Z$ boson: the background from $Z\to\nu\bar\nu$+jets can be calibrated very precisely from the measured $Z\to\ell^+\ell^-$ and $W\to\ell\nu$ processes, and branching ratios down to ${\rm BR}(H\to{\rm inv})\approx 2.5 \times 10^{-4}$ can be probed at 95\%CL~\cite{FCC:2018byv,Contino:2016spe}, a value that approaches the SM rate for $H\to ZZ^*\to 4\nu$, ${\rm BR}\approx 1.1\times 10^{-3}$. This is two orders of magnitude better than at the HL--LHC and a factor of two better than at FCC--ee, and it has important implications for Higgs--portal dark matter, as will be discussed in \S\ref{sec:cosmo-DM}. Exotic Higgs decays into light new particles, e.g.\ $H\to aa$ with $a$ a light pseudoscalar decaying into fermions or photons, or into long--lived particles, can be searched for with sensitivities to branching ratios that are orders of magnitude below those of the HL--LHC, in particular in clean final states~\cite{Contino:2016spe}.

\noindent \underline{Spin and CP properties}.

The CP properties of the Higgs boson will be probed with a much higher sensitivity than at the HL--LHC. For the couplings to gauge bosons, interference effects in CP--odd observables in $ZH$ production with $H\to b\bar b$, in $H\to 4\ell$ decays and in VBF production with $H\to \tau\tau$ allow constraining the coefficients of the CP--violating dimension--six operators with a sensitivity an order of magnitude better than at the HL--LHC and FCC--ee~\cite{Pilkington:2025}. For the Yukawa couplings, the large $t\bar tH$ and $tHq$ samples, in particular at high transverse momenta, give access to the CP--odd component of the top Yukawa coupling, the $tHq$ process being sensitive to the relative sign of the top and $W$ couplings; the $H\to\tau\tau$ channel with the angular correlations of the $\tau$ decay products will similarly improve on the HL--LHC determination of the CP--mixing angle of the $\tau$ Yukawa coupling~\cite{Contino:2016spe}.

\noindent \underline{Multiple Higgs production and the Higgs self--couplings}.

\begin{figure}[!h]
\vspace*{-1mm}
\centering
\includegraphics[width=0.65\textwidth]{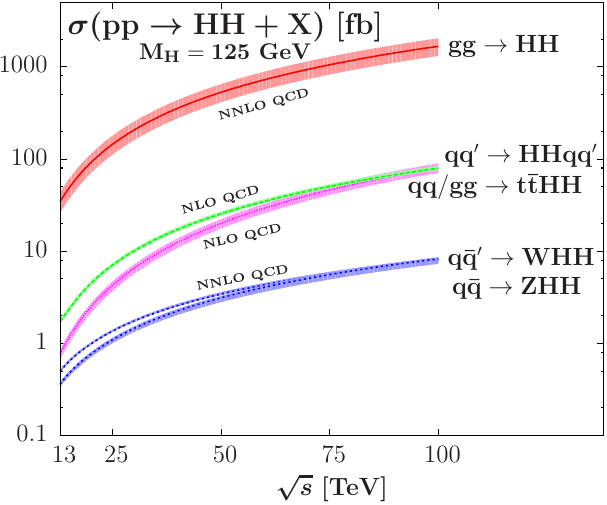}
\vspace*{.1mm}
\caption{The total cross sections for SM Higgs pair production in the various channels at a $pp$ collider as a function of the c.m.\ energy for $M_H=125$ GeV, including the higher--order corrections and with the theoretical uncertainties shown as bands; from Ref.~\cite{Baglio:2015wcg}.}
\label{fig:FCChh-HH}
\vspace*{-1mm}
\end{figure}

The measurement of the trilinear Higgs self--coupling is the flagship of the Higgs program at FCC--hh~\cite{He:2015spf}. The cross sections for Higgs pair production in the main channels are shown in Fig.~\ref{fig:FCChh-HH} as a function of the c.m.\ energy~\cite{Baglio:2015wcg}. Gluon fusion, $gg\to HH$, is by far the dominant process, with a cross section of about 1.7 pb at 100 TeV, about 40 times larger than at 14 TeV. It is followed by $t\bar tHH$ production, which becomes larger than VBF at high energies, both being at the level of 80 fb at 100 TeV, while the double Higgs--strahlung processes $q\bar q\to WHH$ and $ZHH$ have cross sections of about 8 fb only. With 30 ab$^{-1}$, a few times $10^7$ Higgs pairs would thus be produced, several hundred times more than in each HL--LHC experiment, the combined effect of the larger cross section and luminosity.

As at the LHC, the most sensitive channel is $HH\to b\bar b\gamma\gamma$: although its branching ratio is only 0.26\%, the excellent diphoton mass resolution and the full reconstruction of the two Higgs bosons allow an efficient background rejection. The first FCC--hh studies obtained a precision of 5--10\% on $\kappa_\lambda$ from this channel alone, and the CDR quoted a target of 5\% from the combination of channels~\cite{FCC:2018byv,FCC:2018vvp}. A more detailed analysis of the $b\bar b\gamma\gamma$, $b\bar b\tau\tau$ and $b\bar bb\bar b$ final states at 100 TeV led to a precision in the range 3--8\% at 68\%CL, depending on the assumed detector performance and systematic uncertainties~\cite{Mangano:2020sao}, and a subsequent study including the $b\bar b\ell\ell+E_T^{\rm miss}$ final state obtained 3--6\%~\cite{Stapf:2023}. For the 84 TeV baseline, the updated $b\bar b\gamma\gamma$ analysis, which uses deep neural networks for the event classification and a fit to the diphoton mass distribution in categories of $m_{bb}$, gives a statistical precision of 3.5\%, and about 5\% when systematic uncertainties of 1--2\% on the photon and $b$--tagging efficiencies, the luminosity and the signal cross section are included~\cite{Taliercio:2025}. Combined with the $b\bar b\tau\tau$ channel, analyzed with graph neural networks, a precision of about 3\% or better is expected~\cite{FCChh:ESPPU}. The precision would be improved by a better resolution on the $b\bar b$ invariant mass, while the theoretical uncertainty on the $gg\to HH$ cross section, presently at the 10\% level and not included in these analyses, would have to be reduced substantially. 

This should be compared with the precision of about 30\% expected at the HL--LHC (\S\ref{sec:HLLHC-SM}), about 15\% that was projected for the HE--LHC~\cite{CepedaHLLHC}, and the indirect determination at FCC--ee from the loop corrections to single Higgs production, with an accuracy of about 28\% (18\% in combination with the HL--LHC); see \S\ref{sec:ESPP}. A determination of $\kappa_\lambda$ at the few percent level would allow one to test the shape of the Higgs potential: it would probe the deviations of the trilinear coupling by several tens of percent that are expected in scenarios with a strong first--order electroweak phase transition, as well as the deviations of a few percent induced by the loops of heavy particles strongly coupled to the Higgs boson. In addition, VBF double Higgs production at high invariant masses is very sensitive to the quartic $HHVV$ coupling: while $\kappa_{2V}$ is determined with a precision of about 13\% at the HL--LHC, FCC--hh would reach the percent level~\cite{Bishara:2016kjn}. 

Finally, the quartic Higgs coupling can only be accessed directly in triple Higgs production. The first searches for triple Higgs production in the six $b$--jet final state with the Run~II data have set upper limits on the cross section that are still far above the SM prediction, and the expected sensitivity at the HL--LHC is about 86 times the SM rate~\cite{ATLAS:2025HLLHC}. At 100 TeV, the $gg\to HHH$ cross section reaches about 3 fb at LO (see Table~\ref{tab:FCChh-xs}) and about 5 fb when higher--order corrections are included, i.e.\ some $10^5$ events with 30 ab$^{-1}$. The signal extraction in the $b\bar bb\bar b\gamma\gamma$, $b\bar bb\bar b\tau\tau$ or $6b$ channels is extremely challenging in view of the formidable backgrounds, but the quartic coupling could be constrained within a factor of a few~\cite{Papaefstathiou:2015paa,BriefingBook}, a multi--TeV muon collider having a similar sensitivity~\cite{MuonCollider}. The quartic coupling also enters Higgs pair production at the two--loop level, a much weaker effect.\vspace*{-3mm} 

\subsubsection{Heavy Higgs bosons at FCC--hh}
\label{sec:FCChh-BSM}

\noindent \underline{Singlet--like resonances}.

\begin{figure}[!h]
\vspace*{-2.2cm}
\centerline{\includegraphics[scale=0.99]{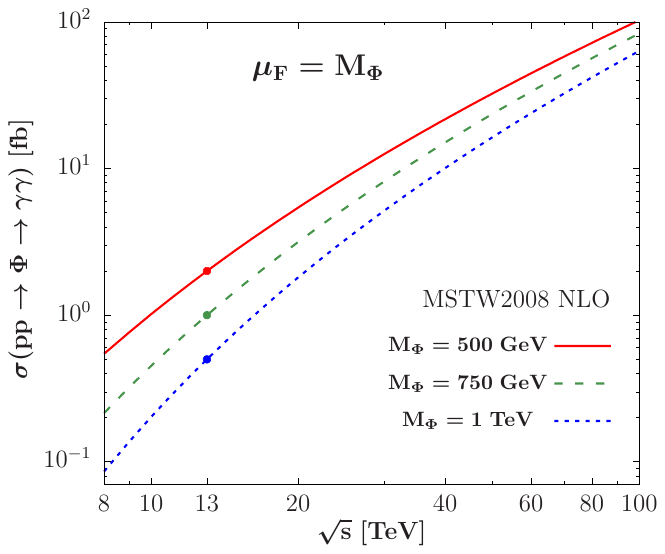}}
\vspace*{-17.8cm}
\caption{Cross sections for the production of a singlet $\phi$ with a mass of 500, 750 and 1000 GeV decaying into two photons in $gg$ fusion at a $pp$ collider as a function of the c.m.\ energy, normalized to $\sigma\times{\rm BR}=1$ fb at 13 TeV for $M_\phi=750$ GeV; from Ref.~\cite{Djouadi:2016eyy}.}
\label{fig:ggPhi-FCChh}
\vspace*{-3mm}
\end{figure}

For the production of a singlet--like scalar or a pseudoscalar resonance $\phi=H/A$ at $pp$ colliders, the gluon fusion mechanism $gg\to\phi$ is in general dominant, as the other processes, Higgs--strahlung $q\bar q\to \phi W, \phi Z$ (as well as $\phi \gamma$) and vector boson fusion $qq \to \phi qq$, involve the electroweak $\phi VV$ couplings which are suppressed either by the mixing with the Higgs doublet (as is the case of a scalar $H$) or, for a pure singlet, by the loop factor. At leading order, the cross section of $gg\to \phi$ is proportional to the $\phi \to gg$ partial width,
\begin{eqnarray}
\sigma(pp \to \phi) = \frac{1}{M_\phi s} C_{gg} \Gamma(\phi \to gg) \, , \quad C_{gg} = \frac{\pi^2}{8} \int_{M_\phi^2/s}^{1} \frac{{\rm d}x}{x} g(x)g\Big(\frac{M_\phi^2}{s x}\Big) \, ,
\label{eq:ggphi}
\end{eqnarray}
where $g(x)$ is the gluon density in the proton at a factorization scale $\mu_F$. The rate at a given c.m.\ energy can thus be obtained from that at another energy simply by rescaling the $gg$ luminosity. This is illustrated in Fig.~\ref{fig:ggPhi-FCChh} for $gg\to\phi\to\gamma\gamma$ for masses $M_\phi=500,750$ and 1000 GeV, with the rate normalized to $\sigma \times {\rm BR}=1$ fb at $\sqrt s=13$ TeV for $M_\phi=750$ GeV, using the MSTW2008 NLO PDFs~\cite{Martin:2009iq} with $\mu_F= M_\phi$~\cite{Djouadi:2016eyy}. For these masses, the cross sections grow by a modest factor of $\approx 1.2$ from 13 to 14 TeV, but by factors of $\approx 10$ and 84 at $\sqrt s= 33$ and 100 TeV, respectively; the latter factor increases rapidly with the mass of the resonance. The uncertainty from the variation of $\mu_F$ between $\frac12 M_\phi$ and $2M_\phi$ is about 20\% at 100 TeV, and the PDF uncertainty is of the same size~\cite{YR2}.

In the case of a heavy singlet scalar $S$ mixing with the SM Higgs boson, discussed in \S\ref{sec:2.1}, all its couplings to SM particles are those of a SM--like Higgs boson of the same mass reduced by the mixing angle $\sin\theta$, and its main decay channels are $S\to WW, ZZ$ and, if the trilinear $Shh$ coupling is sizable, $S\to hh$. The production cross sections at 100 TeV are thus those of a SM--like Higgs boson of mass $M_S$, times $\sin^2\theta$; in the VBF channel, for instance, the cross section for a full--strength $SVV$ coupling stays at the picobarn level for masses up to 2 TeV~\cite{Baglio:2015wcg}, so that mixings as small as $\sin^2\theta\sim 10^{-3}$ still lead to observable rates with high luminosities. Since the mixing angle is constrained by the measurements of the $h$ couplings to $|\sin\theta|\lsim 0.1$--$0.2$ at the HL--LHC and to a few percent at FCC--ee, the direct searches at FCC--hh are complementary: the resonant $gg\to S\to hh$ and $ZZ$ channels probe masses up to a few TeV, and cover a large part of the parameter space of singlet models leading to a strong first--order electroweak phase transition~\cite{Contino:2016spe,FCC:2018byv}.

\noindent \underline{Heavy Higgs production in the MSSM and 2HDMs}.

As discussed in chapters 2 and 3, the heavier $H,A$ and $H^\pm$ states of the MSSM  and of 2HDMs close to the alignment limit have suppressed couplings to gauge bosons, and the main production channels at hadron colliders are those involving heavy quarks: gluon fusion $gg\to H,A$ through top and bottom loops, associated production with heavy quarks $b\bar b\to H,A$ (equivalent to $gg\to b\bar b H/A$) and $pp\to t\bar tH, t\bar tA$, and $pp\to tH^\pm$ for the charged Higgs boson; pair production in $q\bar q$ annihilation and $gg$ fusion has smaller rates~\cite{Tome2}. The corresponding cross sections at the LHC have been discussed in \S\ref{sec:SUSY-prod} for the MSSM and, for $\sqrt s=14$ TeV, summarized in Figs.~\ref{Fig:Type-II-XS-phi} and \ref{Fig:H+-pp} for the Type II 2HDM in the alignment limit. 

\begin{figure}[!h]
\centering
\includegraphics[width=0.99\textwidth]{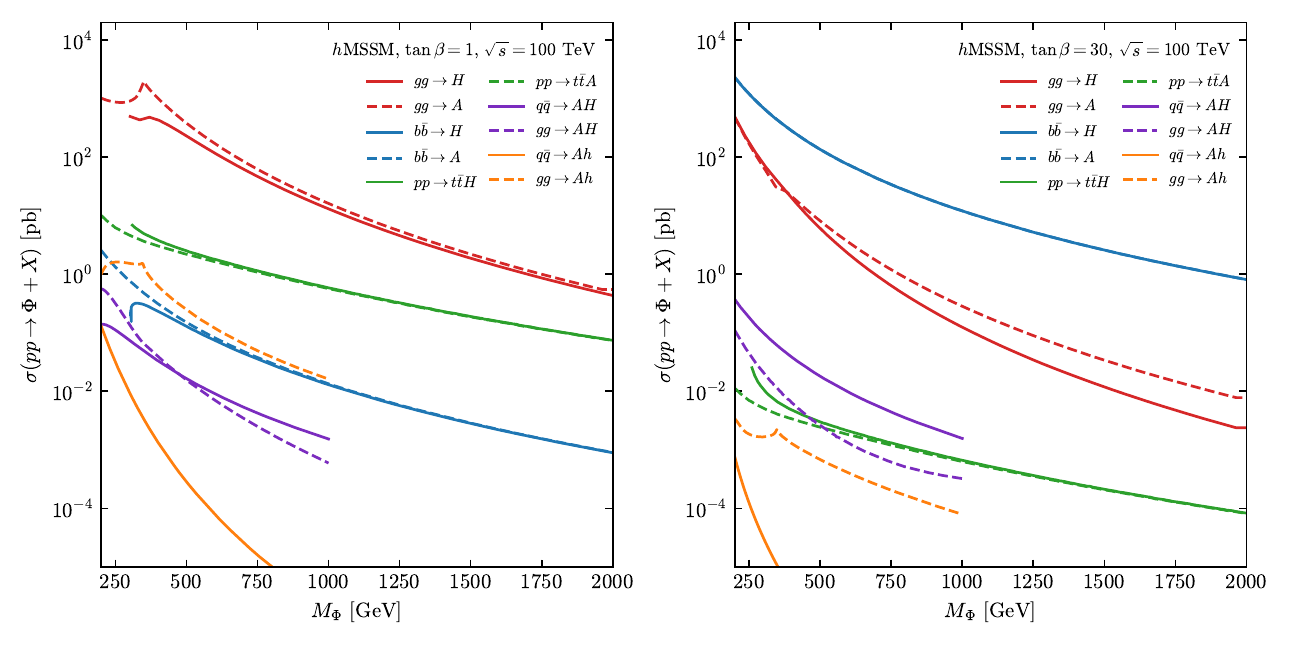}
\vspace*{-3mm}
\caption{The production cross sections of the neutral $\Phi=H,A$ Higgs bosons at a $pp$ collider with $\sqrt s\!=\!100$ TeV in the hMSSM as a function of their masses for $\tb=1$ (left) and $\tb=30$ (right) in various channels;   is obtained from the results of Ref.~\cite{Baglio:2015wcg}.}
\label{fig:FCChh-MSSMxs}
\vspace*{-1mm}
\end{figure}

\begin{figure}[!h]
\vspace*{-2mm}
\centering
\includegraphics[width=0.65\textwidth]{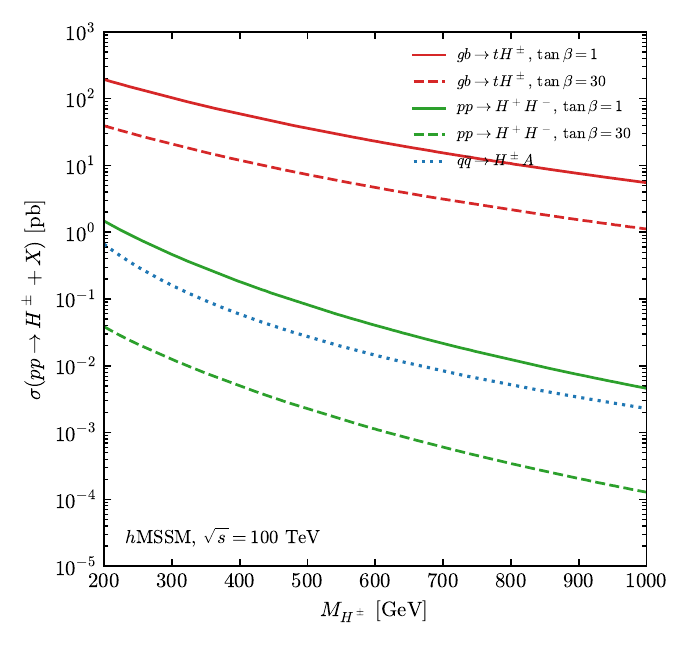}
\vspace*{-2mm}
\caption{The cross sections for the production of the charged Higgs bosons at a $pp$ collider with $\sqrt s=100$ TeV in the hMSSM as a function of $M_{H^\pm}$ in the channels $gb\to tH^\pm$ and $pp\to H^+H^-$ for $\tb=1$ and 30, and $q\bar q'\to H^\pm A$. Obtained from the results of Ref.~\cite{Baglio:2015wcg}; to be compared with Fig.~\ref{Fig:H+-pp} at 14 TeV.}
\label{fig:FCChh-chargedxs}
\vspace*{-2mm}
\end{figure}

The same cross sections at a 100 TeV collider are summarized in Figs.~\ref{fig:FCChh-MSSMxs} and \ref{fig:FCChh-chargedxs} in the hMSSM, as functions of the Higgs masses up to 2 TeV for single production and 1 TeV for pair production, for the two values $\tb=1$ and 30~\cite{Baglio:2015wcg}. The rates include the available higher--order QCD corrections and have been obtained with the programs {\tt SusHi}~\cite{Harlander:2012pb} for $gg\to H/A$ (at NNLO for the top--loop and NLO for the bottom--loop contributions) and $b\bar b\to H/A$ (at NNLO), {\tt HPAIR} for $gg\to AH,Ah$ (at LO) and {\tt Prospino} for $tH^\pm$ and $H^+H^-$, the Drell--Yan type processes $q\bar q\to AH, Ah, H^\pm A$ being evaluated at NLO; see Ref.~\cite{Baglio:2015wcg} for details. In the hMSSM with $\tb=1$, one is not yet in the decoupling regime for $M_A\lsim 350$ GeV, the masses $M_H$ and $M_A$ differ and the couplings of the $H$ state are not exactly those of the $A$ state, while at $\tb=30$ the $H$ and $A$ bosons are almost degenerate in mass and have the same couplings to fermions; in both cases, the results apply also to the Type II 2HDM in the alignment limit for $M_A \gsim 400$ GeV.

At $\tb=1$, the gluon fusion processes, dominated by the top quark loop, have cross sections of the order of the nanobarn at low masses, $\approx 0.2$--$0.4$ nb for $M_\Phi=500$ GeV, 15 pb at 1 TeV and still 0.5 pb at 2 TeV, the CP--odd $A$ state having a slightly larger rate than the CP--even $H$ (and a characteristic peak at the $t\bar t$ threshold). The $t\bar t\Phi$ processes are next, with cross sections of about 2 pb at $M_\Phi=500$ GeV and 0.07 pb at 2 TeV, followed by $b\bar b\to \Phi$ and the pair production processes. Among the latter, $gg\to Ah$ is the most important at low $\tb$, with a rate of 0.25 pb for $M_A=500$ GeV, as the $Ah$ final state is favored by phase space and the top--quark box diagrams are large; the cross sections for $q\bar q\to AH$, which do not depend on $\tb$ in the decoupling limit, and $gg\to AH$ are below 20 fb at $M_A=500$ GeV. At $\tb=30$, $b\bar b \to H/A$ is by far the dominant process, with cross sections of about 140 pb for $M_\Phi=500$ GeV, 12 pb at 1 TeV and almost 1 pb at 2 TeV, followed by gluon fusion which is now dominated by the $b$--quark loop and one to two orders of magnitude smaller; the $t\bar t\Phi$ and pair production processes are strongly suppressed except $q\bar q\to AH$. For intermediate values $\tb \approx \sqrt{m_t/\bar m_b} \approx 7$, the $\Phi tt$ couplings are already suppressed while the $\Phi bb$ couplings are not yet enhanced, and the cross sections are minimal~\cite{Baglio:2015wcg}. 

\begin{figure}[!h]
\vspace*{-3.2cm}
\centerline{\hspace*{-5mm} \includegraphics[scale=1.1]{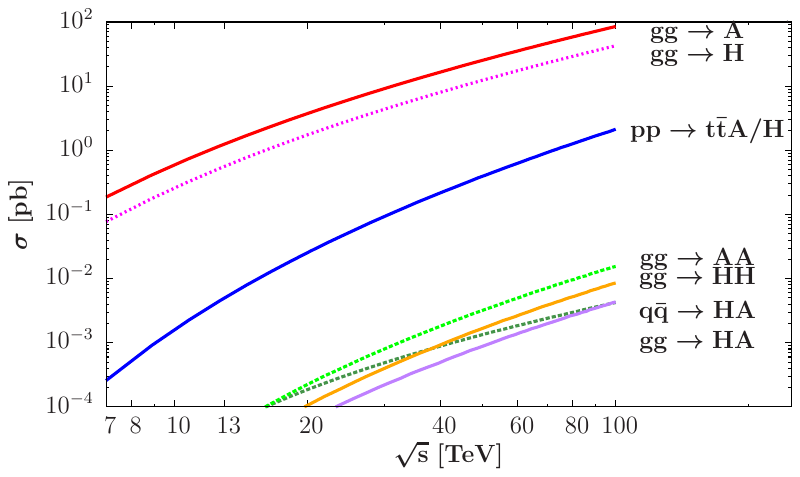}}
\vspace*{-20.8cm}
\caption{Cross sections for single, associated and pair production of the $\Phi=H,A$ bosons at $pp$ colliders as functions of the c.m.\ energy from $\sqrt s=7$ TeV to 100 TeV, for a common mass $M_{\Phi}=750$ GeV, $\tan\beta=1$ and the alignment limit of a 2HDM; from Ref.~\cite{Djouadi:2016eyy}.}
\label{fig:FCChh-2HDMxs}
\vspace*{-1mm}
\end{figure}

Compared to the LHC with $\sqrt s=14$ TeV, the cross sections are enhanced by one order of magnitude for $M_\Phi\approx 200$ GeV, by two orders of magnitude at $M_\Phi\approx 1$ TeV, and by up to three orders of magnitude at $M_\Phi\approx 2$ TeV, as a result of the more favorable phase space. This is illustrated in Fig.~\ref{fig:FCChh-2HDMxs} which shows, in an aligned  2HDM with $\tb\!=\!1$, the variation with the c.m.\ energy from 7 to 100 TeV of the cross sections for single, associated and pair production of the $\Phi=H,A$ states with a common mass $M_\Phi=750$ GeV~\cite{Djouadi:2016eyy}. At $\sqrt s=13$ TeV, the $gg\to\Phi$ cross sections are of the order of 1 pb and they increase to about 100 pb at $\sqrt s=100$ TeV, while the $t\bar t\Phi$ and pair production rates increase even faster.  

The cross sections for the production of the charged Higgs bosons at 100 TeV are summarized in Fig.~\ref{fig:FCChh-chargedxs}. The dominant process for $M_{H^\pm}> m_t$ is $gb\to tH^\pm$ (with the $b$ quark taken from the proton sea in the five flavor scheme): for $\tb=1$, the rates exceed 10 pb for masses up to about 700 GeV and are still at the level of 5 pb for $M_{H^\pm}=1$ TeV, while they are about five times smaller at $\tb=30$ and minimal for $\tb\approx 7$. Charged Higgs pair production, $pp\to H^+H^-$, which is dominated at high energies by $gg$ fusion through quark loops, and associated production with a neutral Higgs boson, $q\bar q'\to H^\pm A$, have cross sections at the level of 10--100 fb for $M_{H^\pm}=500$ GeV and a few fb at 1 TeV. Compared to $\sqrt s=14$ TeV, the rates are about two orders of magnitude larger~\cite{Baglio:2015wcg}.

\noindent \underline{The sensitivity to the heavy Higgs states}.

\begin{figure}[!h]
\vspace*{-4mm}
\centerline{\hspace*{-5mm}
\includegraphics[width=0.53\textwidth]{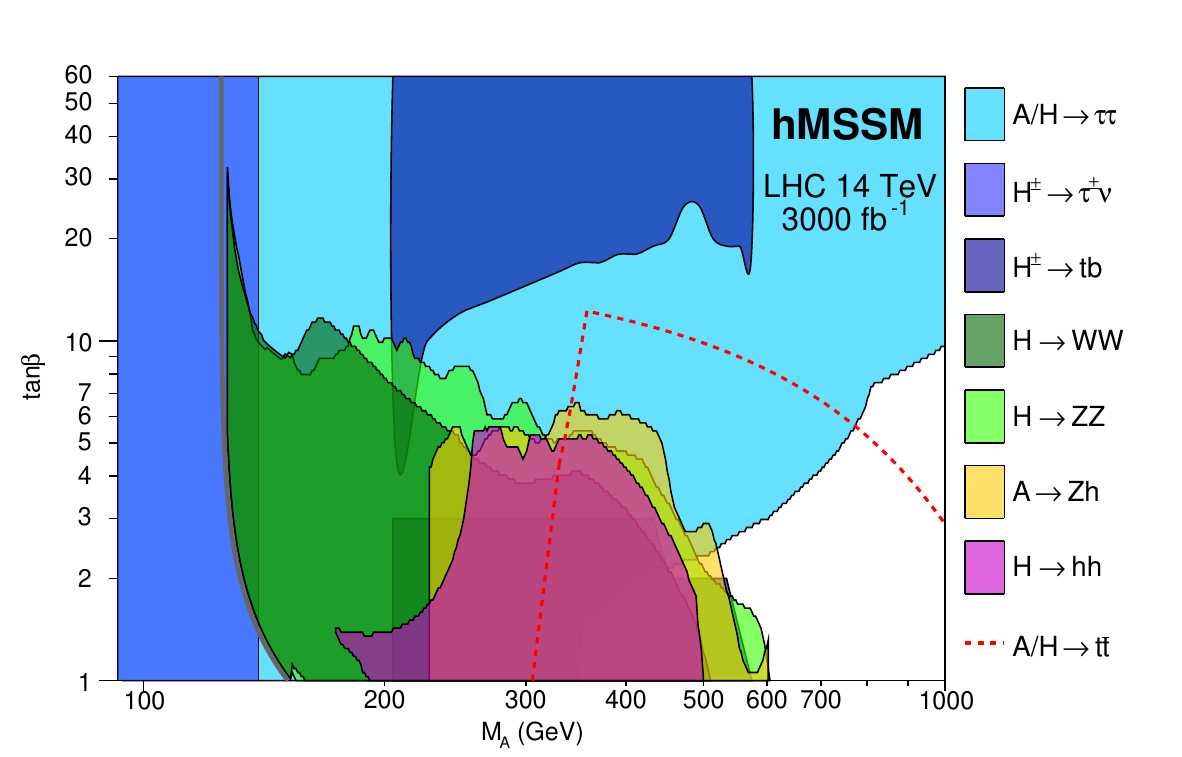}\hspace*{-5mm}
\includegraphics[width=0.53\textwidth]{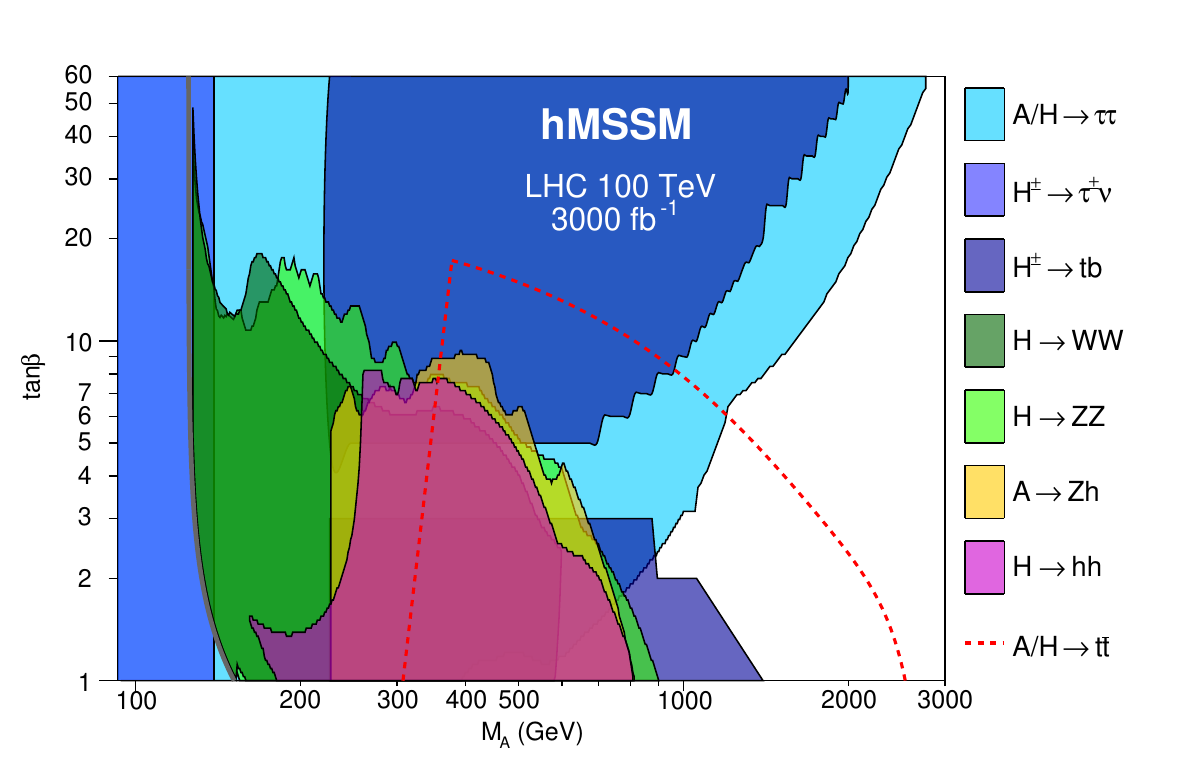}
}
\vspace*{-1mm}
\caption{Projected $2\sigma$ sensitivities in the $[M_A,\tb]$ plane of the hMSSM 
at the HL--LHC with $\sqrt s=14$ TeV (left) and at a 100 TeV collider (right), both with 3 ab$^{-1}$, from the extrapolation of the ATLAS and CMS Run~I searches in the fermionic and bosonic decay channels; the dashed red line shows the naive estimate for $H/A\to t\bar t$; from Ref.~\cite{Baglio:2015wcg}.}
\label{fig:FCChh-sens}
\vspace*{-1mm}
\end{figure}

To illustrate the gain in sensitivity that can be obtained when moving from 14 to 100 TeV, the expected median 95\%CL limits of the ATLAS and CMS searches for the heavy Higgs bosons in the Run~I data have been extrapolated to the HL--LHC and to a 100 TeV collider, both with 3 ab$^{-1}$, assuming that the sensitivity scales with the square root of the number of signal events, that the backgrounds scale as the signal and that the efficiencies do not change~\cite{Djouadi:2015jea,Baglio:2015wcg}. The channels $H/A\to\tau^+\tau^-$, $H^\pm \to \tau\nu, tb$ and, in the hMSSM, the bosonic decays $H\to WW, ZZ, hh$ and $A\to Zh$, have been considered; the important $gg\to H/A\to t\bar t$ channel, not yet analyzed in this context by ATLAS and CMS, is naively estimated from a $Z' \to t\bar t$ search without the interference.  The resulting $2\sigma$ sensitivities are shown in Fig.~\ref{fig:FCChh-sens} in the hMSSM (upper plots).  In a Type II 2HDM in the alignment limit with degenerate heavy Higgs bosons $M_H=M_A=M_{H^\pm}=M_\Phi$, the analysis is exactly the same if only the fermionic channels (in blue) are included.  

\begin{figure}[!h]
\centering
\includegraphics[width=0.99\textwidth]{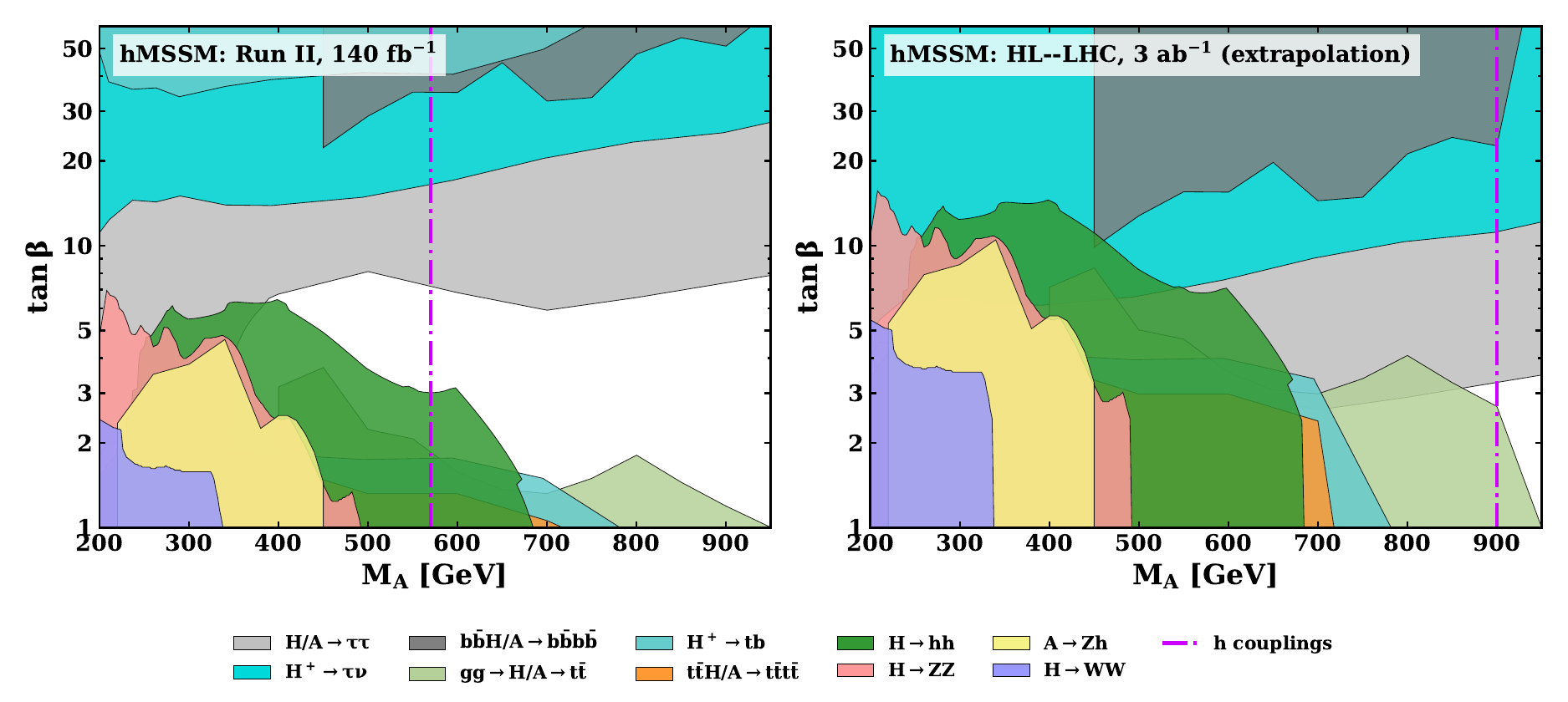}
\vspace*{-2mm}
\caption{The regions of the hMSSM $[M_A,\tb]$ plane excluded by the ATLAS searches with Run~II data (left) and their extrapolation to the HL--LHC with 3 ab$^{-1}$ (right); the vertical lines indicate the constraints from the $h$ couplings.}
\label{fig:hMSSM-HLLHC}
\vspace*{-3mm}
\end{figure}

These projections were obtained from the Run~I analyses. An update based on the Run~II results is shown in Fig.~\ref{fig:hMSSM-HLLHC}, where the regions of the hMSSM parameter space excluded by the ATLAS searches with 140 fb$^{-1}$ (Fig.~\ref{ATLAS-all-hMSSM}) are extrapolated to the HL--LHC with 3 ab$^{-1}$ at 14 TeV, assuming that the cross section limits scale with the square root of the luminosity and that the signal rates scale like $\tan^2\beta$ in the $\tau\tau$, $\tau\nu$ and $b\bar b$ channels and like $\cot^2\beta$ in the other ones; the $h$ coupling constraint is a rough estimate. The intermediate $\tb$ wedge is considerably reduced, but not closed, for $M_A\lsim1$ TeV.

A vast improvement compared to the HL--LHC is obtained. In the very low and very high $\tb$ regions, masses close to 3 TeV can be probed at 100 TeV in, respectively, the $H/A\to t\bar t$ and $H/A\to\tau^+\tau^-$ channels, compared to about 1.5 TeV at the HL--LHC. The two channels intersect at $M_A\approx 1.5$ TeV at 100 TeV, instead of 750 GeV at the HL--LHC, a mass value below which the entire parameter space is covered for all $\tb$ values. For the charged Higgs boson, the reach is 2 TeV for $\tb=60$ and 1.2 TeV for $\tb=1$. In the hMSSM, the bosonic channels $H\to hh, WW, ZZ$ and $A\to Zh$ could be observed up to $M_A\approx 1$ TeV for $\tb\approx 7$. In all cases, the mass reach at 100 TeV is about twice that of the HL--LHC with the same luminosity~\cite{Baglio:2015wcg}. Note that in the aligned 2HDM, the sensitivity in the fermionic channels is the same as in the hMSSM, except at intermediate $\tb$ and low $M_A$ values where it is slightly higher, since the hMSSM is then not yet in the decoupling regime and the branching ratios into fermions are reduced by the bosonic modes. 

These estimates are conservative in several respects. FCC--hh will collect ten times more luminosity than assumed here, and dedicated analyses exploiting the boosted topologies of the heavy Higgs decay products, top and $\tau$ tagging and associated production with heavy quarks, $pp\to b\bar bH/A\to b\bar b t\bar t$, $pp\to t\bar tH/A\to t\bar tt\bar t$ and $pp\to tbH^\pm\to tbtb$, have shown that the sensitivity at 100 TeV could extend up to masses of ${\cal O}(10)$ TeV at large $\tb$, and that the intermediate $\tb$ ``wedge'' region not covered by the $t\bar t$ and $\tau\tau$ searches can be probed~\cite{Hajer:2015gka,Craig:2016ygr}; see also Ref.~\cite{Contino:2016spe}. The exotic decays $A\to HZ$ and $H^\pm\to HW^\pm$, which occur in 2HDMs with large mass splittings as required for a strong first--order phase transition (\S\ref{sec:cosmo-GW}), followed by $H\to t\bar t$, extend this reach further~\cite{Li:2020hao}. Combined with the precise measurements of the couplings of the $h$ boson at FCC--ee, which constrain indirectly the parameter space at low $M_A$, FCC--hh would thus cover the parameter space of the MSSM and 2HDMs up to the multi--TeV scale.

\clearpage
\subsubsection{Heavy new particles decaying into Higgs bosons}
\label{sec:FCChh-HeavyToHiggs}

\noindent \underline{The high--mass reach of FCC--hh}.

\begin{figure}[!h]
\centering
\includegraphics[width=0.95\textwidth]{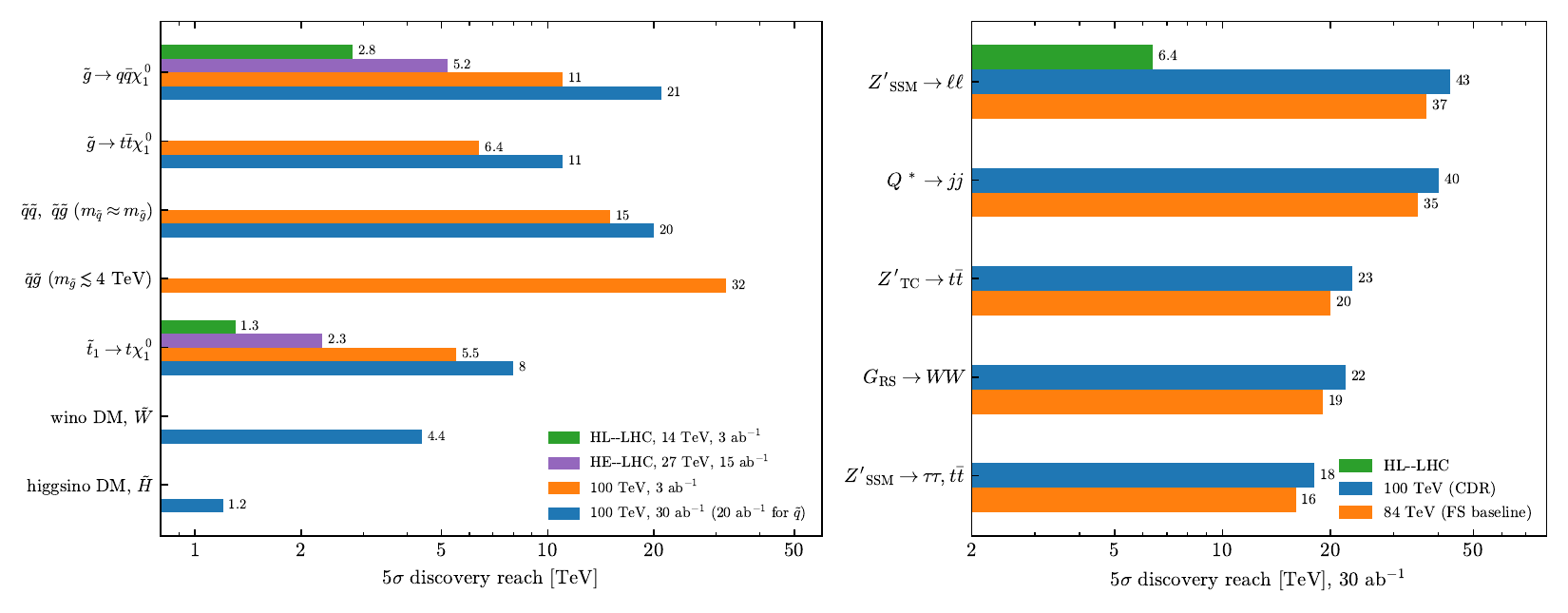}
\vspace*{-2mm}
\caption{The $5\sigma$ discovery reach for new heavy particles at FCC--hh. Left: supersymmetric particles in simplified models with a massless LSP; the HL--LHC and HE--LHC values are shown for comparison when available~\cite{FCC:2018byv,Amaldi:2019,Han:2019susyqcd,Ellis:2015susy,Ellis:2015xba,ArkaniHamed:2015vfh,Saito:2019rtg}. Right: benchmark resonances like sequential $Z'$ bosons at $\sqrt s=100$ TeV and 84 TeV with 30 ab$^{-1}$~\cite{Helsens:2019bfw,FCChh:ESPPU}, compared with the HL--LHC for the $Z'_{\rm SSM}$.}
\label{fig:FCChh-reach}
\vspace*{-3mm}
\end{figure}

The main motivation for a 100 TeV hadron collider is the direct exploration of an energy domain that is almost an order of magnitude beyond that of the LHC. The reach for heavy new particles has been studied in detail for the CDR~\cite{Golling:2016gvc,FCC:2018byv,FCC:2018vvp}, with fast simulations of the reference FCC--hh detector for a series of benchmark resonances~\cite{Helsens:2019bfw}, and it has been extrapolated to the 84 TeV baseline using the parton luminosities~\cite{FCChh:ESPPU}. Some representative values of the $5\sigma$ discovery reach with 30 ab$^{-1}$ are displayed in the right panel of Fig.~\ref{fig:FCChh-reach}. 
A sequential $Z'$ boson with SM--like couplings decaying into $\ell=e, \mu$ pairs could be discovered up to masses of 43 TeV at $\sqrt s=100$ TeV and 37 TeV at 84 TeV, to be compared with about 6.4 TeV at the HL--LHC~\cite{Helsens:2019bfw,FCChh:ESPPU,Snowmass:EFBSM}; in the more difficult $\tau\tau$ and $t\bar t$ channels, the reach is about 18 and 16 TeV. 

For the SUSY particles, the reach depends on the production channel, the decay modes and the mass of the LSP, and the results of several studies, performed in simplified models with a light LSP, are summarized in the left panel of Fig.~\ref{fig:FCChh-reach}. With 30 ab$^{-1}$, the gluino could be discovered up to masses of 20 TeV when it decays into light quarks and the LSP, and 10 TeV when it decays into $t\bar t\chi_1^0$~\cite{FCC:2018byv,Amaldi:2019}, to be compared with 3 TeV at the HL--LHC~\cite{Han:2019susyqcd}. For first and second generation squarks with masses comparable to the gluino mass, the discovery reach is about 15 TeV with 3 ab$^{-1}$ and 20 TeV with 20 ab$^{-1}$~\cite{Ellis:2015susy}, while associated squark--gluino production could probe squarks up to 30--37 TeV if the gluino is lighter, around 4 TeV~\cite{Ellis:2015xba}. The reach for the stops, which are the SUSY particles most closely tied to the naturalness of the electroweak scale, is more limited because of the challenges in reconstructing highly boosted top quarks: it is about 5.5 TeV with 3 ab$^{-1}$ and 8 TeV with 30 ab$^{-1}$, compared to 1.3 TeV at the HL--LHC~\cite{Han:2019susyqcd,ArkaniHamed:2015vfh}. 
Finally, the searches for disappearing charged tracks would allow one to discover a wino or a higgsino LSP up to masses of 4.4 and 1.2 TeV, respectively, i.e.\ above the upper values of about 3.5 and 1 TeV for which these particles can have the relic density required for dark matter~\cite{Saito:2019rtg,FCChh:ESPPU}: FCC--hh would thus conclusively test these thermal dark matter candidates.

Many of these heavy particles, if they exist, will decay into Higgs bosons. This is a consequence of the Goldstone boson equivalence theorem which states that a heavy particle of mass $M\gg M_W$ that decays into longitudinal $W_L$ or $Z_L$ states has in general a comparable decay rate into the SM--like $h$ boson, and in extended Higgs sectors also into the heavier $H,A,H^\pm$ states. Higgs bosons will thus be ubiquitous in the decay products of heavy particles at FCC--hh, as the $W$ and $Z$ bosons were at the LHC, and the Higgs boson, highly boosted and identified as a fat jet with $b\bar b$ substructure or through its $\gamma\gamma$ and $\tau\tau$ decays, will become a standard tool in the searches for new physics. Conversely, the heavy Higgs bosons of extended sectors could decay into the new particles, if kinematically allowed, which modifies the search strategies discussed in \S\ref{sec:FCChh-BSM}. We illustrate these features with three examples: supersymmetric particles, heavy neutral gauge bosons and vector--like quarks; the discussion closely follows the one of \S II.2.2--II.2.3 and \S II.3.4 of Tome~II~\cite{Tome2}, to which we refer for the analytical expressions of the partial decay widths.

\noindent \underline{Heavy Higgs bosons and SUSY particles}.

In \S\ref{sec:SUSY-spectrum}, we assumed that the decays of the heavy MSSM Higgs bosons into supersymmetric particles are unlikely to affect the searches at the LHC: since the Higgs masses accessible at the LHC are below about 1 TeV, the decays would require charginos and neutralinos with masses of a few hundred GeV and with sizable higgsino--gaugino mixing, which are largely excluded by the direct LHC searches~\cite{Djouadi:1996pj}. The situation is very different at FCC--hh, where $H,A,H^\pm$ can be probed up masses of several TeV, while inos, and possibly sleptons and stops, can have masses of ${\cal O}(1\;$TeV) in agreement with all present constraints. 

As the Higgs bosons couple only to mixtures of higgsinos and gauginos, the partial widths into inos are significant when $\mu$ and $M_{1,2}$ are comparable. In the asymptotic regime $M_\Phi \gg |\mu|, M_2$, which is natural at FCC--hh, the sum of the partial widths of a given Higgs state into all ino pairs no longer depends on the SUSY parameters and the branching ratio, the same for $\Phi=H,A$ and $H^\pm$, is given by eq.~(\ref{eq:BR-inos}) of \S\ref{sec:SUSY-spectrum}~\cite{Tome2}; it is then also nearly independent of $M_\Phi$, the only dependence being through the running top and bottom masses. Compared to the case $M_A=600$ GeV shown in Fig.~\ref{Hchi}, where the phase space is restricted, the ino decays are even more important: they are subleading at low $\tb$, where the $\Phi\to t\bar t$ ($tb$) decays dominate, with a branching ratio of about 25\% at $\tb=1$, but they reach a branching ratio of about 90\% for $\tb\approx \sqrt{\overline m_t/\overline m_b}\approx 7$ and remain at the level of 50\% for $\tb=30$. In this regime, the decays of the heavy Higgs bosons into charginos and neutralinos, which subsequently decay into lighter inos and $W,Z,h$ bosons, lead to multi--lepton or multi--jet final states with missing transverse energy, and the invisible decays $H/A\to\chi_1^0\chi_1^0$ to mono--$X$ signatures. The searches in the standard $\tau\tau$ and $t\bar t$ channels of \S\ref{sec:FCChh-BSM} would then be less sensitive, in particular in the intermediate $\tb$ ``wedge'' region. The decays into third--generation sfermions, $\Phi\to\tilde t_i\tilde t_j$, $\tilde b_i\tilde b_j$ and $\tilde\tau_i\tilde\tau_j$, can also be important, as the Higgs couplings to stops are enhanced by the large top mass and mixing parameter $X_t$, and those to sbottoms and staus by $\tb$; see \S II.2.2.4. 

Conversely, the heavy SUSY particles produced at FCC--hh will be a copious source of Higgs bosons. The heavier charginos and neutralinos decay into the lighter ones and a Higgs boson, $\chi_i^0\to\chi_j^0 h,\chi_j^0H,\chi_j^0A$, $\chi_i^\pm\to\chi_j^\pm\Phi$, $\chi_i^\pm\to\chi_j^0H^\pm$ and $\chi_i^0\to\chi_j^\mp H^\pm$, with rates that are comparable to those of the decays into gauge bosons~\cite{Gunion:1987yh,Djouadi:2001fa}; the heavier stop and sbottom decay as $\tilde t_2\to\tilde t_1h$ and $\tilde t_2\to\tilde t_1 Z$, $\tilde t_i \to \tilde b_j H^+$, etc., the $h$ couplings being enhanced by $m_tX_t$; and the gluinos, produced with large rates up to masses of 10--20 TeV, give rise to cascades $\tilde g\to t\bar t\chi_i^0,\, t\bar b\chi_i^-$ in which the inos decay further into Higgs bosons; see \S II.2.3. 

A simple and instructive case is that of a heavy higgsino--like state decaying into a lighter bino--like LSP, $|\mu|\gg M_1$: by the equivalence theorem, the two neutral higgsinos $\tilde h^0_{S,A}=(\tilde h^0_u\pm\tilde h^0_d)/\sqrt2$ decay into $\chi_1^0h$ and $\chi_1^0Z$ with branching ratios $\frac12(1\mp\sin2\beta)$ and $\frac12(1\pm\sin2\beta)$ (or vice--versa, depending on the sign of $\mu$), while the charged higgsino decays into $\chi_1^0W^\pm$. Summed over the two neutral states, the Higgs and $Z$ channels thus have equal rates, a feature which is common to many heavy particles decaying into a lighter one and a boson of the Higgs doublet. At a 100 TeV collider, the pair production of heavy electroweakinos with $\chi^\pm \chi^0 \to W^\pm h + E_T^{\rm miss}$ and $h\to b\bar b$ has been shown to be one of the most sensitive channels, extending considerably the reach for winos decaying into a bino LSP compared to the LHC~\cite{Gori:2014oua,Golling:2016gvc}. 

\noindent \underline{Heavy stop decays into Higgs bosons}.

A particularly interesting example, discussed in \S II.2.3.3~\cite{Tome2}, is that of the decays of the heavier top squark into the lighter one and a Higgs boson, $\tilde t_2\to\tilde t_1 \Phi$ with $\Phi=h,H,A$, and into the lighter sbottom and a charged Higgs boson, $\tilde t_2\to\tilde b_1H^+$. They compete with the decays into gauge bosons, $\tilde t_2\to\tilde t_1Z$ and $\tilde b_1W^+$, and with the decays into top or bottom quarks and charginos, neutralinos or gluinos. Since the masses of the stops required by $M_h=125$ GeV in the MSSM are of the order of several TeV, as discussed in \S\ref{sec:SUSY-RC}, these decays are a natural target for FCC--hh.  The partial decay widths read~\cite{Tome2}
\bea
\Gamma(\tilde t_2\to\tilde t_1\Phi)&=&\frac{G_F}{2\sqrt2\pi}\,\frac{g^2_{\Phi\tilde t_1\tilde t_2}}{m_{\tilde t_2}}\,\lambda^{1/2}_{\tilde t_1\Phi}\, , \qquad \Gamma(\tilde t_2\to\tilde b_1H^+)=\frac{G_F}{2\sqrt2\pi}\,\frac{g^2_{H^+\tilde t_2\tilde b_1}}{m_{\tilde t_2}}\,\lambda^{1/2}_{\tilde b_1H^\pm}\, ,  \\
\Gamma(\tilde t_2\to\tilde t_1Z)&=&\frac{\sqrt2\, G_F}{64\pi}\, \sin^22\theta_t \, m_{\tilde t_2}^3\,\lambda^{3/2}_{\tilde t_1Z}\, , \qquad\ \ 
\Gamma(\tilde t_2\to\tilde b_1W^+)=\frac{\sqrt2\, G_F}{8\pi}\, \sin^2\theta_t\, m_{\tilde t_2}^3\,\lambda^{3/2}_{\tilde b_1W}\, , \nonumber
\label{eq:stop2-widths}
\eea
where $\lambda_{ij}$ is the usual phase-space function  and some widths are written in terms of the stop mixing angle $\theta_t$  only. The Higgs--stop couplings  are given in \S II.1.2.4.
When the stops are much heavier than the gauge and Higgs bosons, the equivalence theorem relates the decays: 
\bea
\Gamma(\tilde t_2\to\tilde t_1h)\simeq\Gamma(\tilde t_2\to\tilde t_1Z)\simeq \textstyle\frac12 \Gamma(\tilde t_2\to\tilde b_1W^+) 
\, ,
\label{eq:stop-equiv}
\eea
the last relation holding for a mostly right--handed $\tilde t_2$, for which the $\tilde b_L$ state is almost degenerate with $\tilde t_1$. The pattern $h:Z:W=1:1:2$ is the same as for a singlet vector--like top partner discussed below, a consequence of the fact that the decay proceeds through the top Yukawa coupling into the four components of the Higgs doublet. If the heavier Higgs bosons are accessible, the decays into the components of the second doublet, $\tilde t_2\to\tilde t_1H,\tilde t_1A$ and $\tilde b_1H^+$, follow the same $1:1:2$ pattern, with a strength set by $m_t(\mu+A_t\cot\beta)$ instead of $m_tX_t$; for large values of $\mu$, they can then dominate the $\tilde t_2$ decays. 

\begin{figure}[!h]
\centering
\includegraphics[width=0.9\textwidth]{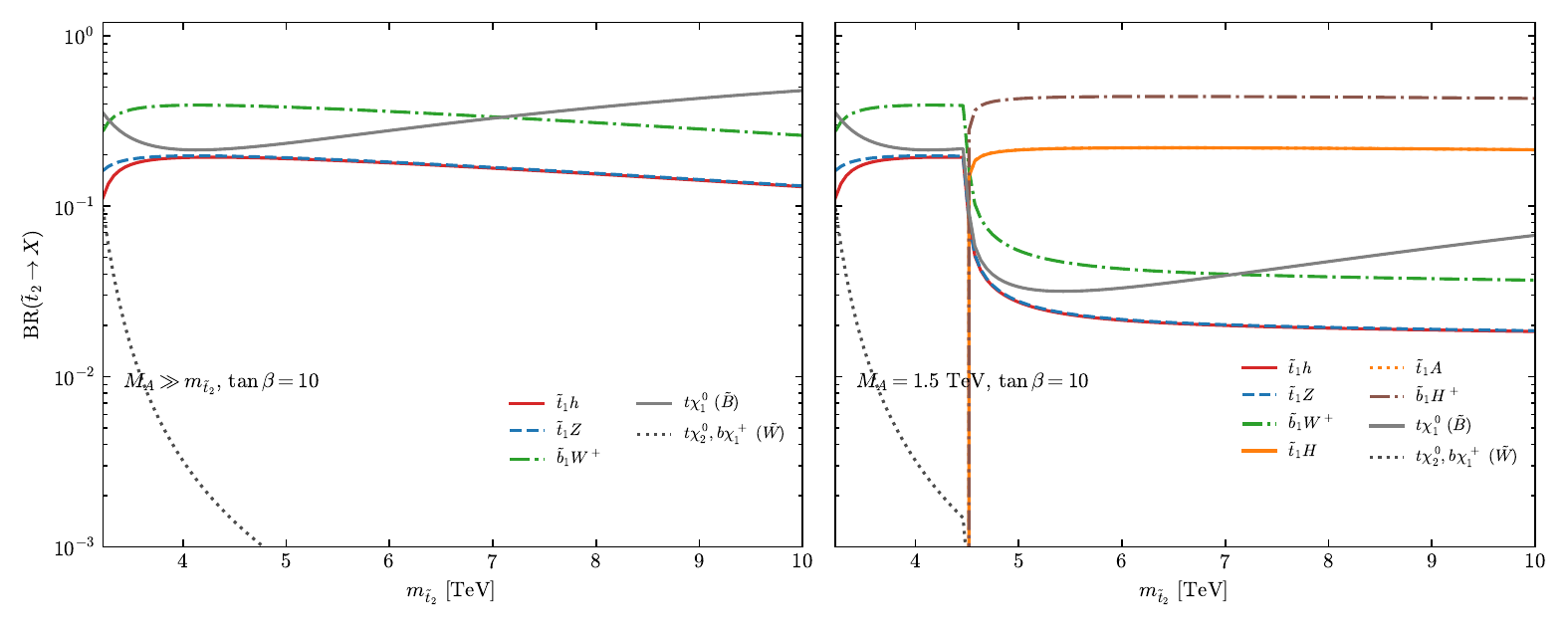}
\vspace*{-2mm}
\caption{The branching ratios of the heavier stop $\tilde t_2$ as a function of its mass for $\tb=10$, $m_{\tilde Q}=3$ TeV (and $m_{\tilde U}$ varied), $X_t=3$ TeV, $\mu=10$ TeV, $M_1=1$ TeV, $M_2=2$ TeV and a heavy gluino, in the decoupling limit with $M_A\gg m_{\tilde t_2}$ (left) and for $M_A=1.5$ TeV (right). The decays into the lighter stop or sbottom and a Higgs or gauge boson, and into pure bino and wino states, are included; the lighter stop has a mass $m_{\tilde t_1}\simeq 3$ TeV.}
\label{fig:stop2}
\vspace*{-5mm}
\end{figure}

This is illustrated in Fig.~\ref{fig:stop2}, where the branching ratios of $\tilde t_2$ are shown as a function of its mass in a scenario with a mostly left--handed $\tilde t_1$ of mass $\simeq 3$ TeV, a mostly right--handed $\tilde t_2$ with a mass between 3.2 and 10 TeV, $X_t=3$ TeV, $\tb=10$, heavy higgsinos and gluinos ($|\mu|=10$ TeV, $M_3\gg m_{\tilde t_2}$) and lighter bino and wino states, $M_1=1$ TeV and $M_2=2$ TeV. In the left panel, the heavy Higgs bosons are decoupled: the decays $\tilde t_2\to\tilde t_1h$, $\tilde t_1Z$ and $\tilde b_1W^+$ have branching ratios of 10--20\%, 10--20\% and 25--40\%, respectively, approaching the expected $1:1:2$ ratio away from the threshold, the remainder being essentially the decay into the top quark and the bino--like LSP, which becomes dominant at the highest masses as its width grows like $m_{\tilde t_2}$ while those of the bosonic decays decrease like $m_t^2X_t^2/m_{\tilde t_2}$; the decays into winos, which couple only to the small $\tilde t_L$ component of $\tilde t_2$, play a role only close to the threshold where the stop mixing is larger. In the right panel, $M_A=1.5$ TeV and, as soon as they are kinematically open, the decays into $\tilde t_1H$, $\tilde t_1A$ and $\tilde b_1H^+$ dominate, with branching ratios of about 22\%, 22\% and 44\%, because of the large value of $\mu$. In the latter case, the cascade $pp\to\tilde t_2\tilde t_2^*\to \tilde t_1\tilde t_1^*+HA, H^+H^-$ provides a new and $\tb$--independent source of heavy Higgs bosons at FCC--hh, as was the case in $Z'$ decays. Since stops with masses of several TeV would be produced in large numbers at FCC--hh (see Fig.~\ref{fig:FCChh-reach}), the study of these decays into Higgs bosons, together with that of the gauge boson channels, would allow one to determine the stop mixing and the parameters $X_t$ and $\mu+A_t\cot\beta$ which govern the radiative corrections to $M_h$ and the Higgs couplings to stops.

\noindent \underline{Heavy neutral gauge bosons decaying into Higgs bosons}.

Heavy neutral gauge bosons $Z'$ are predicted in many extensions of the SM, in particular in grand unified theories based on the E$_6$ group, in models with extra space dimensions or with a strongly interacting sector~\cite{Langacker:2008yv,Hewett:1988xc}. Besides the decays into SM fermion pairs, which provide the cleanest discovery channel, $Z'\to e^+e^-,\mu^+\mu^-$~\cite{Dittmar:2003ir}, they can decay into the Higgs bosons~\cite{Gherghetta:1996yr,Langacker:2008yv}. Consider a $Z'$ boson associated with an additional U(1)$'$ symmetry with gauge coupling $g'$, under which the two Higgs doublets $\Phi_1,\Phi_2$ of hypercharge $+\frac12$ have charges $Q_1$ and $Q_2$ (in a supersymmetric model, $Q_1=-Q'_{H_d}$ and $Q_2=Q'_{H_u}$). In the $M_{Z'}\gg M_\Phi$ and alignment limits, the partial widths into Higgs final states are given by 
\bea
\Gamma(Z'\to \Phi_i\Phi_j)=\frac{g'^2 M_{Z'}}{48\pi}\, C_{ij}^2\, \lambda_{ij}^{3/2}\, , \qquad \Gamma(Z'\to f\bar f)=\frac{g'^2 M_{Z'}}{24\pi}\, N_c\,(Q_{f_L}^2+Q_{f_R}^2) \, , \quad \quad \\
\label{eq:Zprime-widths}
C_{Zh, W^+W^-}\!=\! Q_1c^2_\beta\!+\!Q_2s^2_\beta, \  C_{HA,H^+H^-}=Q_1s^2_\beta\!+\!Q_2c^2_\beta, \ C_{ZH, hA, W^\pm H^\mp}\!=\!\textstyle\frac12s_{2\beta}(Q_1\!-\!Q_2)\, , \nonumber
\eea
with the phase--space $\lambda_{ij}$ and $s_\beta = \sin \beta$, etc.  The $W^\pm H^\mp$ channel counts twice, as it includes both charge states. A first consequence of the equivalence theorem is the equality $\Gamma(Z'\to Zh)=\Gamma(Z'\to W^+W^-)$, which holds for any heavy neutral vector boson coupled to the Higgs current, independently of the details of the $Z$--$Z'$ mixing. A second one is the existence of the Higgs pair channels $Z'\to HA$, $H^+H^-$, which have the same partial widths, and of the ``mixed'' channels $Z'\to ZH, hA, W^\pm H^\mp$, which are present only if the two doublets have different U(1)$'$ charges.

\begin{figure}[!h]
\vspace*{-2mm}
\centering
\includegraphics[width=0.92\textwidth]{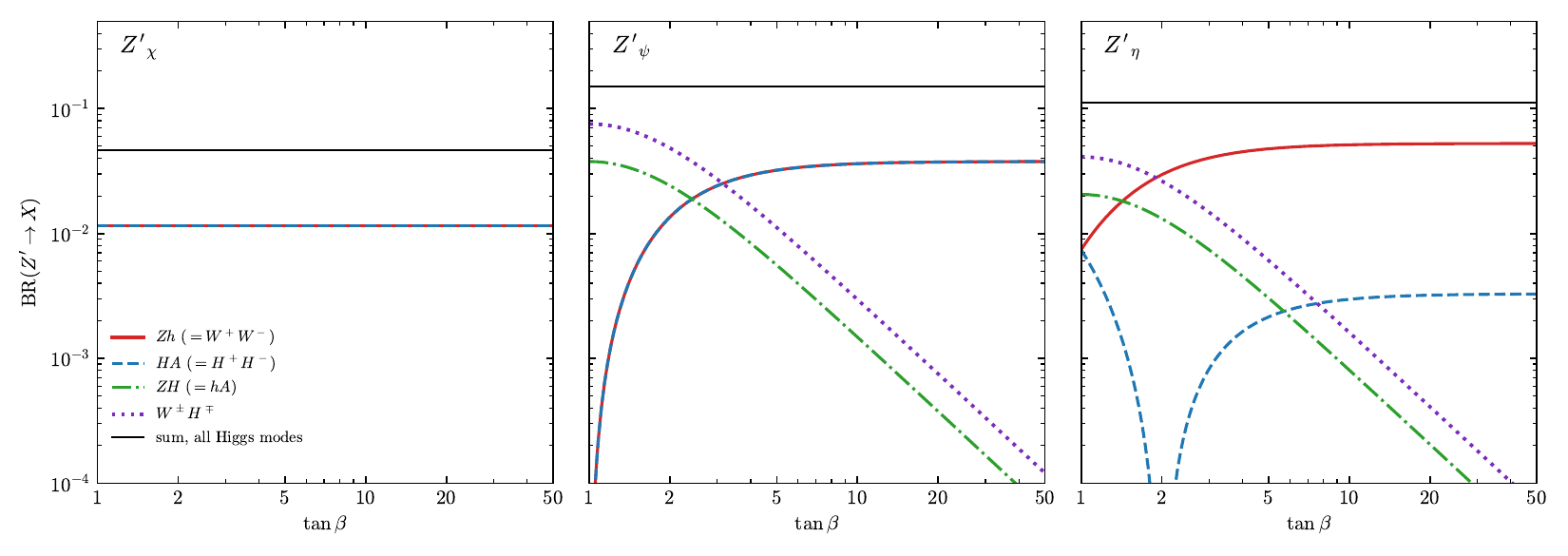}
\vspace*{-4mm}
\caption{The branching ratios of the E$_6$ bosons $Z'_\chi$ (left), $Z'_\psi$ (center) and $Z'_\eta$ (right) into the Higgs final states $Zh$ ($=W^+W^-$), $HA$ ($=H^+H^-$), $ZH$ ($=hA$) and $W^\pm H^\mp$, and the sum of all these channels, as a function of $\tb$, in an aligned  2HDM with all Higgs masses much smaller than $M_{Z'}$; only decays into SM fermions and Higgs bosons are included..}
\label{fig:Zprime-BR}
\vspace*{-3mm}
\end{figure}

The resulting branching ratios are shown in Fig.~\ref{fig:Zprime-BR} as a function of $\tb$ for the three standard E$_6$ bosons $Z'_\chi$, $Z'_\psi$ and $Z'_\eta$, assuming that the $Z'$ decays only into the SM fermions and the five Higgs bosons (and Goldstones) of a 2HDM, all much lighter than the $Z'$. For the $Z'_\chi$ boson, the two Higgs doublets have the same charge and only the $Zh,WW,HA$ and $H^+H^-$ channels are present, each with a branching ratio of about 1\% independently of $\tb$. For the $Z'_\psi$ boson, the charges of the two doublets are opposite: the $Zh$, $WW$, $HA$ and $H^+H^-$ channels are proportional to $\cos^22\beta$ and vanish for $\tb=1$, while the mixed channels are proportional to $\sin^22\beta$ and are maximal there; the sum of the Higgs and gauge boson channels is about 15\% for all $\tb$ values. The $Z'_\eta$ case is intermediate, with BR$(Z'\to Zh)\approx 5\%$ at large $\tb$. The total widths are $\Gamma_{Z'}/M_{Z'}\approx 1.2\%$, 0.6\% and 0.7\% in the three cases for $g'\approx\sqrt{5/3}\, g_Y$. If the supersymmetric partners and the exotic fermions of the 27 representation of E$_6$ are light enough to be produced in $Z'$ decays, the branching ratios are reduced accordingly, but the new decay channels, such as $Z'\to\chi_i\chi_j$ and $\tilde f\tilde f$, lead to additional Higgs bosons in the cascades~\cite{Gherghetta:1996yr}. 

At FCC--hh, these channels offer two new opportunities. First, for a $Z'$ boson discovered in the dilepton channel with a mass of several tens of TeV, the measurement of its decays into $Zh$ and $WW$, with highly boosted final states, and of their ratio, which should be equal to one, would establish that the $Z'$ couples to the Higgs current and determine the U(1)$'$ charges of the Higgs doublets, in particular the combination $Q_1\cos^2\beta+Q_2\sin^2\beta$. Second, the decays $Z'\to HA$ and $H^+H^-$ provide a new production mechanism for the heavy Higgs bosons, with a rate that is not suppressed by the Higgs couplings to quarks and therefore independent of $\tb$. For a $Z'$ boson with a mass of a few TeV, which would be produced with very large rates at FCC--hh, the resonant $Z'\to HA\to t\bar tt\bar t$, $b\bar b b\bar b$ or $\tau\tau b\bar b$ and $Z'\to H^+H^-\to t\bar b\bar t b$ channels would lead to a large number of heavy Higgs pairs with a characteristic kinematics, allowing to probe heavy Higgs masses up to $\frac12 M_{Z'}$ even in the intermediate $\tb$ region where the direct production processes are suppressed. 

\noindent \underline{Event rates in the two scenarios}.

\begin{figure}[!h]
\vspace*{-2mm}
\centering
\includegraphics[width=0.9\textwidth]{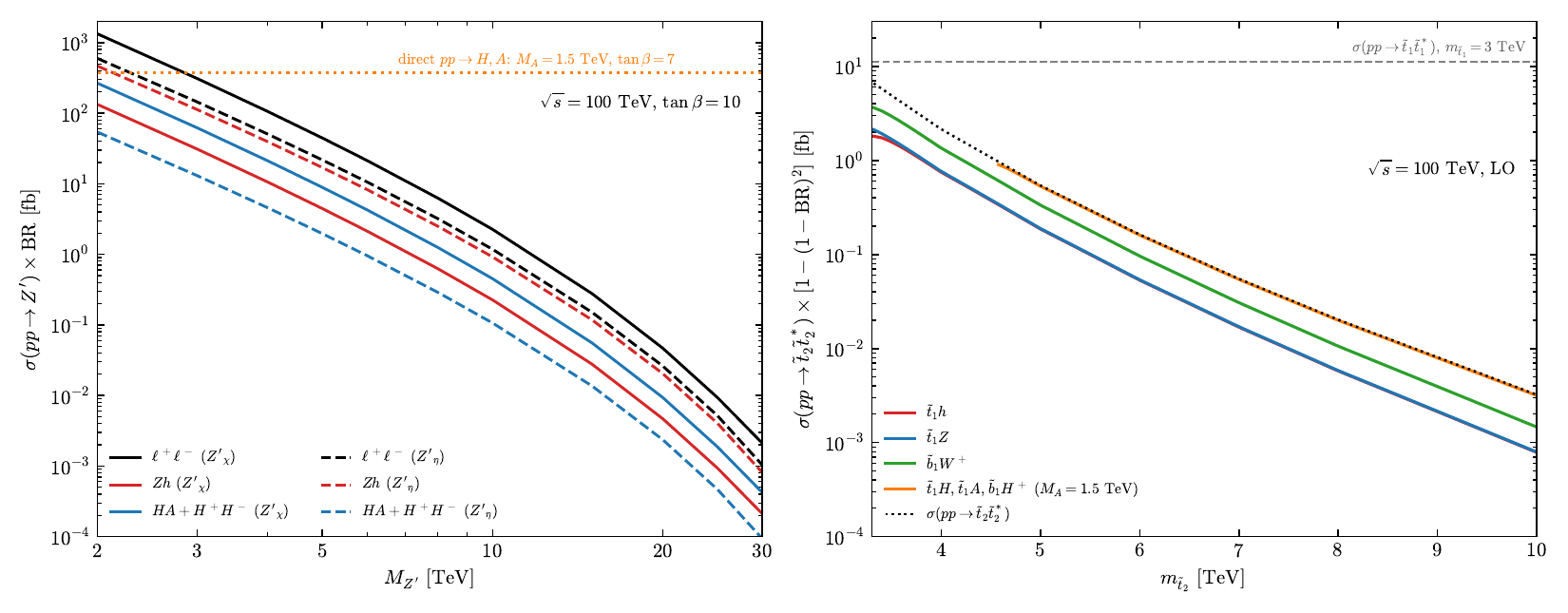}
\vspace*{-3mm}
\caption{Cross sections times branching ratios at $\sqrt s\!=\!100$ TeV at LO. Left: $\sigma(pp\to Z')\times{\rm BR}$ for the $Z'_\chi/Z'_\eta \to  \ell^+\ell^-$, $Zh$ and $HA+H^+H^-$ channels as a function of $M_{Z'}$; the dotted line shows the direct $H/A$ production rates of $H/$ with $M_A=1.5$ TeV and $\tb=7$. Right: $\sigma(pp\to\tilde t_2\tilde t_2^*)$ times the probability that at least one $\tilde t_2$ decays into $\tilde t_1h$, $\tilde t_1Z$, $\tilde b_1W^+$ and into $\tilde t_1H$, $\tilde t_1A$, $\tilde b_1H^+$ (for $M_A=1.5$ TeV), for the scenario of Fig.~\ref{fig:stop2}; the dashed line indicates the rate for $\tilde t_1\tilde t_1^*$ production with $m_{\tilde t_1}=3$ TeV.}
\label{fig:Zprime-stop-xsBR}
\vspace*{-3mm}
\end{figure}

To assess the potential of these new sources of Higgs bosons, the production cross sections times branching ratios at $\sqrt s\!=\!100$ TeV are shown in Fig.~\ref{fig:Zprime-stop-xsBR}. The cross sections have been evaluated at LO with the NNPDF3.1 NLO PDFs~\cite{NNPDF:2017mvq} and the scale set to $M_{Z'}$ (a $K$-factor of about 1.5 is in general present).  In the left panel, the rates for $pp\to Z'\to \ell^+\ell^-$, $Zh$ and $HA+H^+H^-$ are shown as functions of $M_{Z'}$ for the $Z'_\chi$ and $Z'_\eta$ bosons, assuming $\tb\!=\!10$ and Higgs masses much smaller than $M_{Z'}$. For $M_{Z'}\!=\!10$ TeV, the cross section is about 20 fb, so that with 30 ab$^{-1}$ one would have, in the $Z'_\chi$ case, about $7\times 10^4$ dilepton events, $7\times 10^3$ $Zh$ events and as many $WW$ events, and $1.4\times 10^4$ $HA$ and $H^+H^-$ pairs; in the $Z'_\eta$ case, the $Zh$ rate is close to the dilepton one. In the right panel, the rates for the production of at least one $h$, $Z$, $W$ or heavy Higgs boson in $pp\to\tilde t_2\tilde t_2^*$ are shown for the scenario of Fig.~\ref{fig:stop2}: for $m_{\tilde t_2}=5$ TeV, the pair production cross section is about 0.5 fb and, with 30 ab$^{-1}$, one would have about 6000 events with at least one $h$ boson in the decoupling case, and $1.6\times 10^4$ events with at least one heavy Higgs boson when $M_A=1.5$ TeV.

These numbers should be compared with those of the standard production channels which an order of magnitude larger 
cross sections; heavy Higgs production in the decays of heavy $Z'$ is thus not competitive in terms of rates, but it provides signatures which are much more distinctive, with resonant structures in the invariant masses of the Higgs pair and of the Higgs plus the accompanying particle, and which give access to couplings that cannot be probed otherwise: the U(1)$'$ charges of the Higgs doublets in the $Z'$ case, and the stop mixing and the parameters $X_t$ and $\mu+A_t\cot\beta$ in the stop case. Similarly, for the $Z'$ itself, the rates for the Higgs channels are not far below that of the dilepton discovery channel and, for stops, decays into Higgs bosons compete with the standard decays into tops and neutralinos.

\noindent \underline{Vector--like quarks}.

Vector--like quarks, i.e.\ heavy quarks whose left-- and right--handed components have the same gauge quantum numbers and which can thus have a mass term not generated by the Higgs mechanism, appear in many extensions of the SM, in particular in composite Higgs models where they are the partners of the top quark that cut off the quadratically divergent contributions to the Higgs mass. A vector--like top partner $T$ that is a singlet under SU(2) mixes with the top quark and decays as $T\to bW^+$, $tZ$ and $th$; by the equivalence theorem, the three branching ratios are in the ratios 2:1:1 for $m_T\gg m_t$, exactly as in the heavy stop decays discussed above, while for a $T$ partner belonging to a doublet, the decays $T\to tZ$ and $th$ dominate with equal rates. These states can be produced in pairs through the strong interaction, with a cross section that depends only on their mass, or singly, in association with a light quark and a $b$ quark through $bW$ fusion or with a top quark, with rates that depend on the mixing with the top quark or on additional couplings. 

\begin{figure}[!h]
\centering
\includegraphics[width=0.95\textwidth]{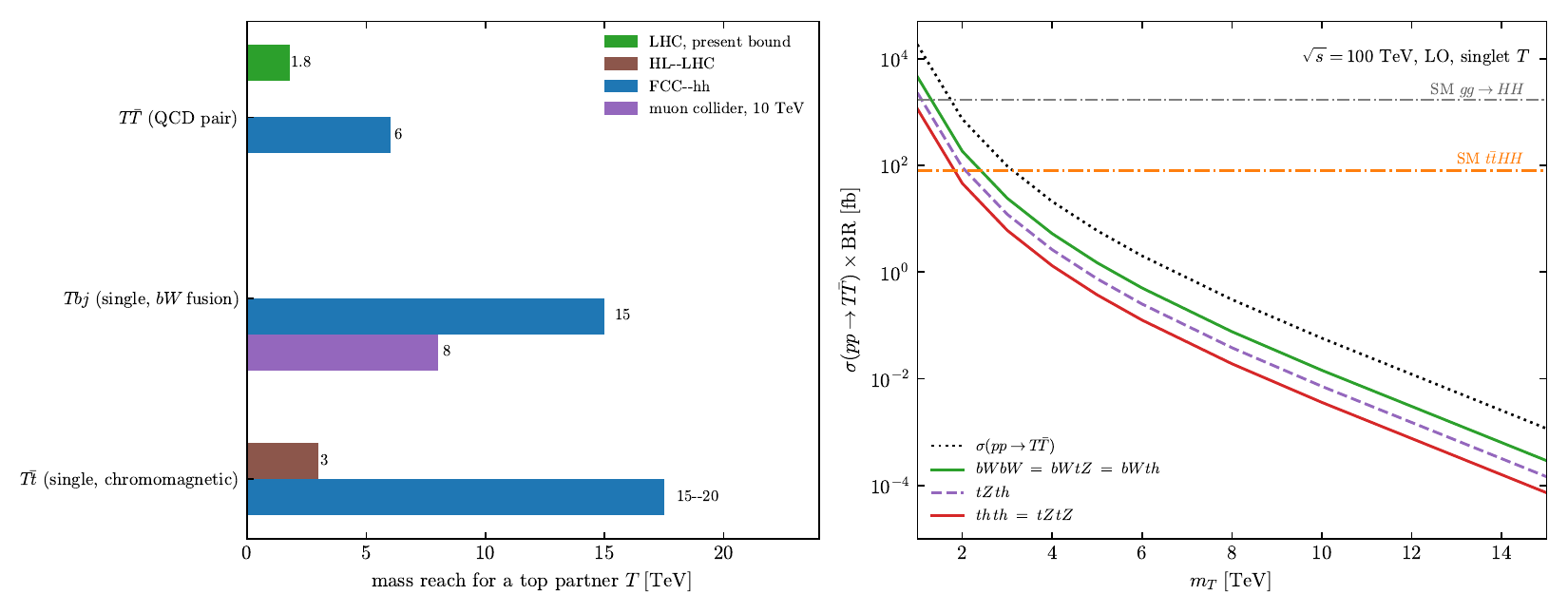}
\vspace*{-2mm}
\caption{Left: mass reach for a vector--like top partner $T$ in pair production and in single production through $bW$ fusion and through chromomagnetic interactions: present LHC bound, HL--LHC, FCC--hh and a 10 TeV muon collider~\cite{ArkaniHamed:2015vfh,BriefingBook,Belyaev:2022chromo}. Right: the LO cross section for $pp\to T\bar T$ at $\sqrt s=100$ TeV and the cross sections times branching ratios for the various final states of a singlet $T$ 
compared with the SM rates for $hh$ production.} 
\label{fig:VLQ}
\vspace*{-3mm}
\end{figure}

The expected mass reach is summarized in the left panel of Fig.~\ref{fig:VLQ}. For pair production, the present LHC bound is about 1.5--2 TeV depending on the decay pattern, and FCC--hh would extend it to about 6 TeV~\cite{ArkaniHamed:2015vfh}. Single production, which falls less rapidly with the mass, gives a higher but model--dependent reach: in the $bW$ fusion mode, the FCC--hh would probe singlet top partners up to about 15 TeV for large mixing, compared to about 8 TeV at a 10 TeV muon collider~\cite{BriefingBook}, while single production through chromomagnetic interactions in composite models would allow one to reach masses of 15--20 TeV, compared to 3 TeV at the HL--LHC~\cite{Belyaev:2022chromo}. The right panel of Fig.~\ref{fig:VLQ} shows the cross section for $pp\to T\bar T$ at 100 TeV, evaluated at LO as above, times the branching ratios for the various final states, assuming the 2:1:1 pattern of a singlet $T$. The cross section is about 0.7 pb for $m_T=2$ TeV, 6 fb for $m_T=5$ TeV and 0.06 fb for $m_T=10$ TeV; with 30 ab$^{-1}$, a $T$ quark with a mass of 5 TeV would thus lead to about $8\times 10^4$ events with at least one Higgs boson and $10^4$ events with two Higgs bosons in the final state $T\bar T\to t\bar t hh$. For $m_T\lsim 1.8$ TeV, i.e.\ close to the present LHC bound, the latter rate exceeds that of the SM process $pp\to t\bar thh$, about 80 fb at 100 TeV (see Table~\ref{tab:FCChh-xs}), and it is only one to two orders of magnitude below the $gg\to hh$ rate. Vector--like quarks are thus a potentially important source of multi--Higgs final states. 

In summary, heavy new particles at FCC--hh will generically decay into Higgs bosons, with rates that are fixed by the equivalence theorem in terms of those into longitudinal gauge bosons. The SM--like Higgs boson will thus become a tool for the discovery and the characterization of new physics, while the heavier Higgs bosons of extended sectors could be produced in the decays of heavier states, with smaller rates than in the direct channels but with very distinctive signatures and, conversely, decay into lighter new particles. These processes complement the direct searches and the precision measurements discussed in the previous subsections, and they illustrate the central role that the Higgs sector will continue to play in the exploration of the energy frontier.

\clearpage

\subsection{The Higgs boson in cosmology and astroparticle physics}
\label{sec:cosmo}

The Higgs boson is not only the key to the generation of particle masses: as the only known elementary scalar field, it may also have played a central role in the history of the Universe~\cite{Shaposhnikov:2026}. The value of the Higgs field changed during the cosmological evolution, from possibly very large values in the earliest moments to zero in the hot plasma and then to its present value $v=246$ GeV when the Universe cooled down below the electroweak scale. 

The properties of the Higgs boson measured at the LHC therefore have direct implications for cosmology: the shape of the Higgs potential at large field values determines whether the 
Higgs field could have driven cosmic inflation and whether our electroweak vacuum survived the early Universe; the nature of the transition from the symmetric phase to the Higgs phase determines whether the baryon asymmetry of the Universe could have been generated at the electroweak scale, and whether a stochastic background of gravitational waves (GWs) was produced; and the Higgs boson could be the portal through which the dark matter (DM) of the Universe interacts with ordinary matter~\cite{HiggsInflation,Caprini:2019egz}. 

Conversely, cosmological and astrophysical observations probe the Higgs sector at energies, temperatures and scales that are inaccessible to colliders~\cite{Caprini:2019egz}. In this section, we briefly review these connections, first discussing the role of the Higgs field in the early Universe, then the electroweak phase transition and the associated gravitational waves in the SM and in its extensions discussed previously, and finally the Higgs portal to dark matter.

\subsubsection{The Higgs boson in the early Universe}
\label{sec:cosmo-early}

\noindent \underline{Higgs inflation.} Cosmological inflation, a period of accelerated expansion preceding the radiation--dominated epoch, explains in a unified way the observed large--scale homogeneity, isotropy and flatness of the Universe, and the origin of the primordial density perturbations that seeded the formation of cosmic structures. The simplest realization invokes a scalar field, the inflaton, slowly rolling in a sufficiently flat potential. In most models, the inflaton is a new particle whose mass and couplings, and thus the physics of reheating, are essentially free parameters. Since the discovery of the Higgs boson established the existence of an elementary scalar field in Nature, it is natural to ask whether it could play the role of the inflaton. This is the idea of Higgs inflation~\cite{HiggsInflation,Bezrukov:2010jz,Rubio:2018ogq}: in the presence of gravity, the Higgs field can have a non--minimal coupling to the Ricci scalar $R$,
\beq
{\cal L}\supset-\xi_h\,\Phi^\dagger\Phi\,R\, ,
\label{eq:xiR}
\eeq
which is in fact required by the renormalization of the theory in curved space--time. For large values of the coupling, $\xi_h\simeq4.7\times10^4\sqrt\lambda$, i.e.\ of order $10^3$--$10^4$, the potential in the Einstein frame becomes exponentially flat at field values $h\gsim M_P/\sqrt{\xi_h}$, allowing for slow--roll inflation with the Higgs field itself. The model contains only one new parameter, which is fixed by the amplitude of the observed density perturbations, and it makes definite predictions for the spectral index and the tensor--to--scalar ratio,
\beq
n_s\simeq1-\frac2N\simeq0.965\, ,\qquad r\simeq\frac{12}{N^2}\simeq0.003\, ,
\label{eq:nsr}
\eeq
with $N\approx55$--60 the number of e--folds between the horizon exit of the CMB scales and the end of inflation, in excellent agreement with the Planck observations~\cite{Planck:2018jri}. A unique feature of Higgs inflation is that, since the couplings of the Higgs boson to all SM particles are known, the physics of reheating after inflation is fixed: the energy of the Higgs condensate is rapidly transferred to the SM particles, leading to a high reheating temperature, of order $10^{13}$--$10^{15}$ GeV~\cite{Shaposhnikov:2026}, and the number of e--folds is computable. The scenario has been the subject of intense discussions, concerning in particular the breakdown of perturbative unitarity at the scale $M_P/\xi_h$, well below the Planck scale, and the dependence of the predictions on the formulation of gravity (metric, Palatini or Einstein--Cartan), which are reviewed in Ref.~\cite{Shaposhnikov:2026}.

\underline{The stability of the electroweak vacuum in the early Universe.} As discussed in chapter~1, for the measured values of the Higgs and top quark masses, the Higgs quartic coupling becomes negative at a scale of about $10^{10}$ GeV, and the electroweak vacuum is metastable with a lifetime much longer than the age of the Universe. In the early Universe, however, the Higgs field may have explored large field values, either through quantum fluctuations during inflation, of order $h_I/2\pi$ with $h_I$ the Hubble rate during inflation, or through thermal fluctuations after reheating. The survival of our vacuum then places constraints on the cosmological history, for instance on the scale of inflation or on the couplings of the Higgs field to the inflaton and to the curvature~\cite{Espinosa:2007qp,Shaposhnikov:2026,Espinosa:2018eve}. Higgs inflation itself requires the quartic coupling to remain positive up to the inflationary scale, which is possible if the top quark mass is slightly below its present central value, a further illustration of the importance of a precise determination of the top quark mass discussed in chapter~1.

\begin{figure}[!h]
\vspace*{-2mm}
\centering
\includegraphics[width=0.75\textwidth]{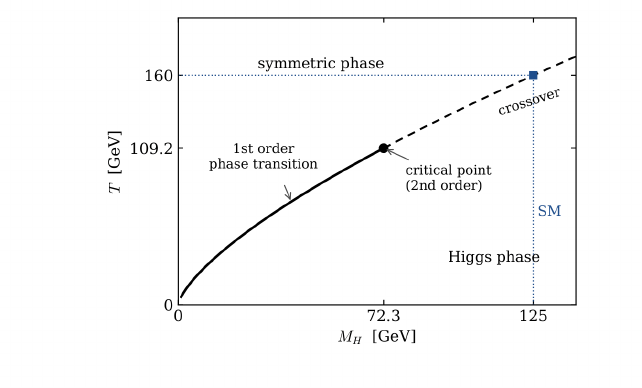}
\vspace*{-5mm}
\caption{The schematic phase diagram of the SM in the plane of the Higgs mass and the temperature. The line of first--order phase transitions ends at a critical point at $M_H\!\simeq\!72\,$GeV and $T\!\simeq\!109$ GeV; for $M_H\!=\!125$ GeV, there is a smooth crossover at $T \! \simeq \! 160$ GeV. The positions of the critical point and of the crossover are taken from lattice studies; from~\cite{Shaposhnikov:2026}.}
\label{fig:SMphase}
\vspace*{-3mm}
\end{figure}

\underline{The electroweak transition.} At high temperatures, the thermal corrections to the Higgs potential modify its mass parameter: neglecting the field--dependent effects, the effective potential reads
\beq
V(T)=m^2(T)\,\Phi^\dagger\Phi+\lambda(\Phi^\dagger\Phi)^2\, ,\qquad m^2(T)=-m^2+\kappa T^2\, ,\qquad \kappa=\frac{\lambda}{2}+\frac{3g^2}{16}+\frac{g'^2}{16}+\frac{y_t^2}{4}\, ,
\label{eq:VT}
\eeq
where the four contributions to $\kappa$ come from the Higgs self--interaction, the SU(2) and U(1) gauge bosons and the top quark, respectively~\cite{Shaposhnikov:2026}. Since $\kappa>0$, the mass parameter changes sign at a temperature $T_c^2=M_H^2/(2\kappa)$, above which the minimum of the potential is at $\Phi=0$: the Universe is in the ``symmetric'' phase. When the Universe cools down, it moves to the Higgs phase, through a first--order or second--order phase transition, or through a smooth crossover. What happens depends on the parameters of the theory and, in the SM, on the Higgs mass only. Close to the transition, perturbation theory breaks down because of the infrared behavior of the bosonic modes in the plasma; the problem was solved by constructing an effective three--dimensional theory of the SU(2)$\times$U(1) gauge bosons and the Higgs doublet, which was studied with lattice simulations~\cite{Kajantie,Csikor:1998eu}. The resulting phase diagram of the SM is shown in Fig.~\ref{fig:SMphase}: the line of first--order phase transitions, present for light Higgs bosons, ends at a critical point at
\beq
M_H=72.3\pm0.7~{\rm GeV}\, ,\qquad T=109.2\pm0.8~{\rm GeV}\, ,
\label{eq:SMendpoint}
\eeq
where the transition is of second order and in the universality class of the three--dimensional Ising model. For larger Higgs masses, there is no phase transition at all, but only a smooth crossover. For the measured Higgs mass, the electroweak crossover takes place at a temperature $T\simeq160$ GeV~\cite{DOnofrio:2014rug}, the temperature at which the Higgs condensate $\langle\Phi^\dagger\Phi\rangle$ changes most rapidly. It is important to note that there is no local gauge--invariant order parameter distinguishing the symmetric and Higgs phases, and the terms ``symmetry breaking'' and ``symmetry restoration'' are only a convenient shorthand~\cite{Shaposhnikov:2026}.

\underline{Baryogenesis.} The observed baryon asymmetry of the Universe requires the three Sakharov conditions~\cite{Sakharov:1967dj}: baryon number violation, C and CP violation, and departure from thermal equilibrium. The SM potentially contains all three ingredients~\cite{Kuzmin:1985mm}. Baryon and lepton numbers are violated by the electroweak anomaly, through non--perturbative transitions between topologically distinct vacua of the SU(2) gauge fields, which are exponentially suppressed at zero temperature but are rapid at high temperature, where they proceed through thermal ``sphaleron'' configurations; lattice simulations have shown that these transitions are frozen out at $T_{\rm sph}\simeq130$ GeV~\cite{DOnofrio:2014rug}. CP violation is present through the Kobayashi--Maskawa phase, and a strong first--order phase transition would provide the departure from equilibrium, through the expanding bubbles of the Higgs phase. Electroweak baryogenesis in the SM, however, fails for two reasons: the CP violation of the CKM matrix is far too small at the electroweak temperature, and, as we have just seen, there is no phase transition but only a smooth crossover for $M_H=125$ GeV. The baryon asymmetry must therefore be generated by new physics, either at the electroweak scale, through an extended Higgs sector providing a strong first--order phase transition and new sources of CP violation, as discussed below, or at higher scales, for instance through leptogenesis~\cite{Fukugita:1986hr}, in which a lepton asymmetry generated in the decays of heavy right--handed neutrinos is converted into a baryon asymmetry by the sphaleron processes. In the minimal extension of the SM by three right--handed neutrinos with masses below the electroweak scale, the $\nu$MSM~\cite{Asaka:2005pn}, the CP violation in the Yukawa couplings of these neutrinos to the Higgs field generates the baryon asymmetry through their oscillations~\cite{Akhmedov:1998qx}, the lightest of them being a keV--scale DM candidate~\cite{Shaposhnikov:2026}.

\underline{Gravity and naturalness.} Finally, the Higgs boson raises questions at the interface with gravity, which we only mention here. The hierarchy between the electroweak and Planck scales, the smallness of the cosmological constant, to which the Higgs vacuum energy contributes, and the near--criticality of the Higgs potential, which sits close to the boundary between stability and metastability, are puzzles whose solution may involve gravity and the cosmological history of the Universe; they are discussed in detail in Ref.~\cite{Shaposhnikov:2026}.

\subsubsection{Electroweak phase transitions and gravitational waves}
\label{sec:cosmo-GW}


If the electroweak transition is of first order, it proceeds through the nucleation of bubbles of the Higgs phase in the symmetric one. Below the critical temperature, a new minimum appears in the potential, becomes deeper than the symmetric one, and the metastable symmetric phase decays through the nucleation of bubbles, with a rate per unit volume $\Gamma\sim T^4e^{-S_3/T}$, where $S_3$ is the three--dimensional Euclidean action of the critical bubble. The nucleation temperature $T_n$, at which about one bubble is nucleated per Hubble volume and Hubble time, corresponds to $S_3/T_n\approx140$ at the electroweak scale~\cite{Arcadi:2022lpp}. The bubbles then expand, collide and fill the Universe. A transition is called strong when the Higgs vacuum expectation value at $T_n$ satisfies $v_n/T_n\gsim1$; this condition is required for electroweak baryogenesis, since otherwise the sphaleron transitions inside the bubbles wash out the generated asymmetry. The phase transition is characterized by two parameters, its strength $\alpha$, the ratio of the released vacuum energy to the radiation energy density, and its inverse duration $\beta/h_n$,
\beq
\alpha=\frac{\Delta\epsilon}{\rho_{\rm rad}}\Big|_{T_n}\, ,\qquad \frac{\beta}{h_n}=T_n\,\frac{d(S_3/T)}{dT}\Big|_{T_n}\, ,
\label{eq:alphabeta}
\eeq
where $\Delta\epsilon$ is the difference in vacuum energy between the false and true vacua and $h_n$ the Hubble rate at $T_n$.


A first--order phase transition generates a stochastic background of gravitational waves~\cite{Caprini:2015zlo,Caprini:2019egz}. A single spherical bubble does not radiate, but the collisions of bubbles, the sound waves in the plasma induced by the expanding bubble walls, and the subsequent magneto--hydrodynamic turbulence do. The resulting spectrum, $h^2\Omega_{\rm GW}\simeq h^2\Omega_{\rm col}+h^2\Omega_{\rm sw}+h^2\Omega_{\rm turb}$, is usually dominated by the sound--wave contribution, whose peak amplitude scales as
\beq
h^2\Omega_{\rm sw}^{\rm peak}\simeq1.2\times10^{-6}\left(\frac{h_n}{\beta}\right)\left(\frac{\kappa_{\rm sw}\,\alpha}{1+\alpha}\right)^2\left(\frac{100}{g_*}\right)^{1/3}v_w\,\Upsilon\, ,
\label{eq:GWsw}
\eeq
where $v_w$ is the bubble wall velocity, $\kappa_{\rm sw}$ the efficiency of the conversion of the vacuum energy into bulk motion of the plasma, $g_*$ the number of relativistic degrees of freedom and $\Upsilon\leq1$ a suppression factor accounting for the finite lifetime of the sound waves~\cite{Arcadi:2022lpp}. The signal is thus larger for strong ($\alpha$ large) and slow ($\beta/h_n$ small) transitions. For transitions at the electroweak scale, the GW spectrum peaks at frequencies of the order of milli--Hertz today, precisely in the range of the future space--based interferometer LISA~\cite{LISA:2017pwj}, as well as of the proposed BBO and DECIGO detectors. The detection of such a stochastic background would thus provide a unique probe of the Higgs potential in the early Universe, complementary to the measurements of the Higgs self--couplings at colliders discussed in \S\ref{sec:1.3.4}, \ref{sec:HLLHC} and \ref{sec:FCChh}.


As discussed above, there is no phase transition in the SM for the measured Higgs mass, but only a smooth crossover~\cite{Kajantie,Shaposhnikov:2026}: neither electroweak baryogenesis nor a GW background can be generated. A strong first--order phase transition requires new physics coupled to the Higgs field, which modifies the shape of the Higgs potential at finite temperature: either new bosonic states, whose thermal loops generate a cubic term and thus a barrier in the effective potential, or a tree--level barrier generated by the mixing with new scalar fields. In both cases, the new states cannot be too heavy, typically below the TeV scale, and they modify the Higgs self--coupling: a strong first--order phase transition typically requires a deviation of the trilinear coupling $\lambda_{hhh}$ by several tens of percent from its SM value~\cite{Huang:2016cjm}, which could be tested at the HL--LHC and, in a decisive manner, at the FCC--hh. The simplest examples are the singlet extensions and the 2HDMs discussed in the previous sections.

\begin{figure}[!h]
\centering
\begin{minipage}[c]{0.5\textwidth}\centering\includegraphics[width=\textwidth]{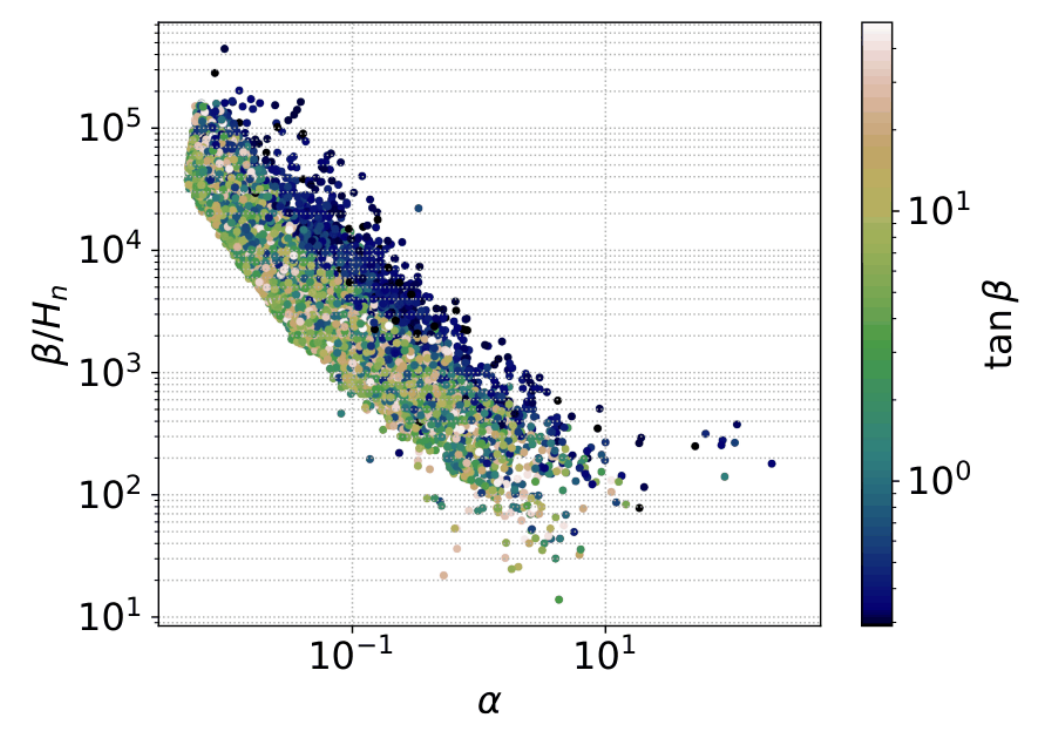}\end{minipage}\hspace*{-2mm}
\begin{minipage}[c]{0.5\textwidth}\centering\includegraphics[width=\textwidth]{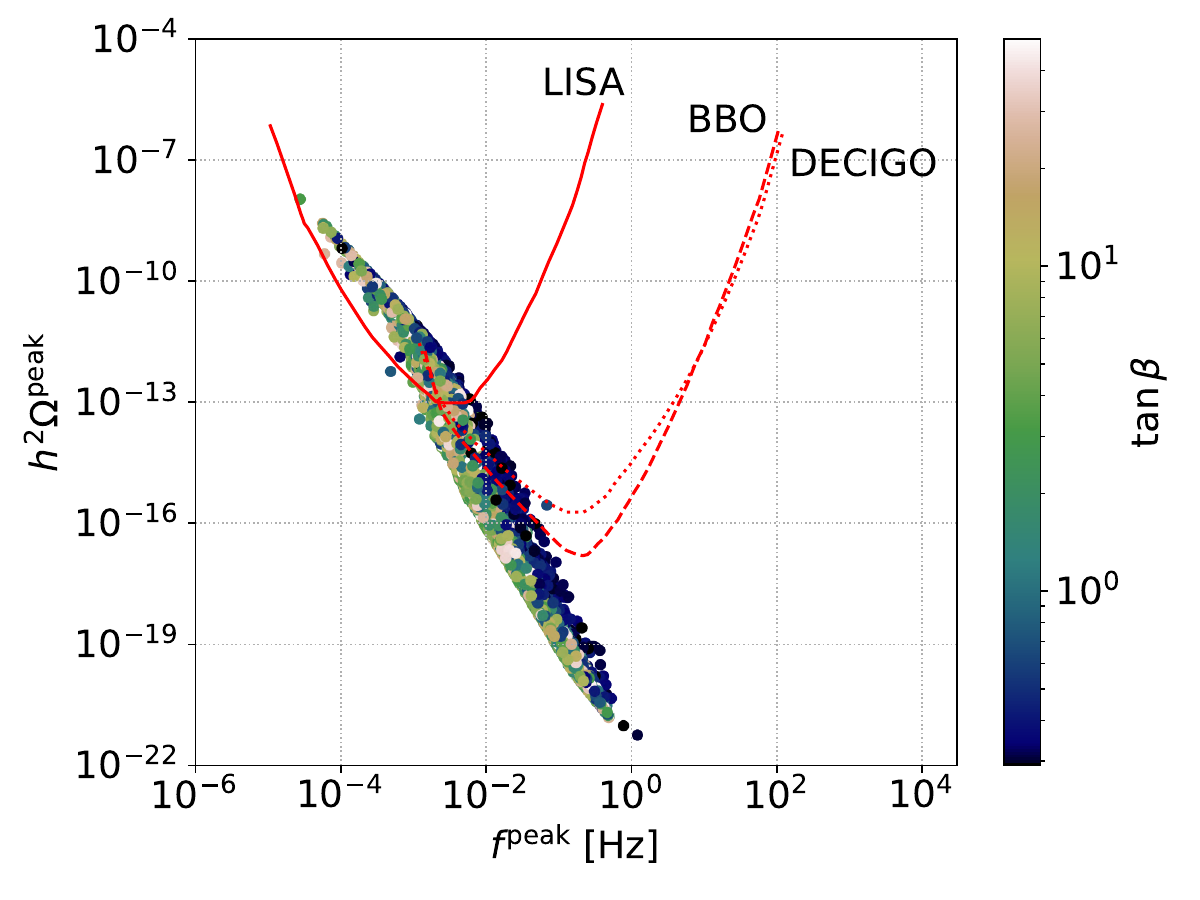}\end{minipage}
\caption{Strong first--order electroweak phase transitions in the 2HDM (Type II, alignment limit): the inverse duration $\beta/H_n$ versus the strength $\alpha$ of the transitions (left) and the peak amplitude of the GW signal as a function of the peak frequency, compared with the sensitivity curves of LISA, BBO and DECIGO (right); the color code indicates the value of $\tan\beta$; from Ref.~\cite{Arcadi:2022lpp}.}
\label{fig:GW2HDM}
\end{figure}

In the 2HDM, the thermal loops of the additional Higgs bosons $H,A,H^\pm$ can generate a strong first--order phase transition if some of these states have sizable couplings to the SM--like Higgs boson, which requires large mass splittings between them~\cite{Dorsch:2014qja,Biekotter:2022kgf}. Typically, the pseudoscalar $A$ should be heavier than the CP--even $H$ by more than about 200 GeV, which leads to a characteristic ``smoking gun'' signature at the LHC, the decay $A\to ZH$~\cite{Dorsch:2014qja}, which is actively searched for by the ATLAS and CMS collaborations. The regions of parameter space with strong transitions, close to the alignment limit, are compatible with all present constraints. Some of the points with the strongest transitions, however, lead to ``vacuum trapping'', in which the Universe remains in the symmetric phase, a phenomenon that limits the size of the GW signal that can be obtained~\cite{Biekotter:2022kgf}. The results of a scan of the 2HDM parameter space are shown in Fig.~\ref{fig:GW2HDM}~\cite{Arcadi:2022lpp}: the left panel shows the correlation between the strength $\alpha$ and the inverse duration $\beta/H_n$ of the transitions, the slower transitions being the stronger ones, while the right panel shows the peak amplitude of the GW spectrum as a function of the peak frequency, compared with the sensitivities of LISA, BBO and DECIGO. A fraction of the points could be detected by LISA, while BBO and DECIGO would probe a larger part of the parameter space.

\begin{figure}[!h]
\centering
\vspace*{-1mm}
\includegraphics[width=0.68\textwidth]{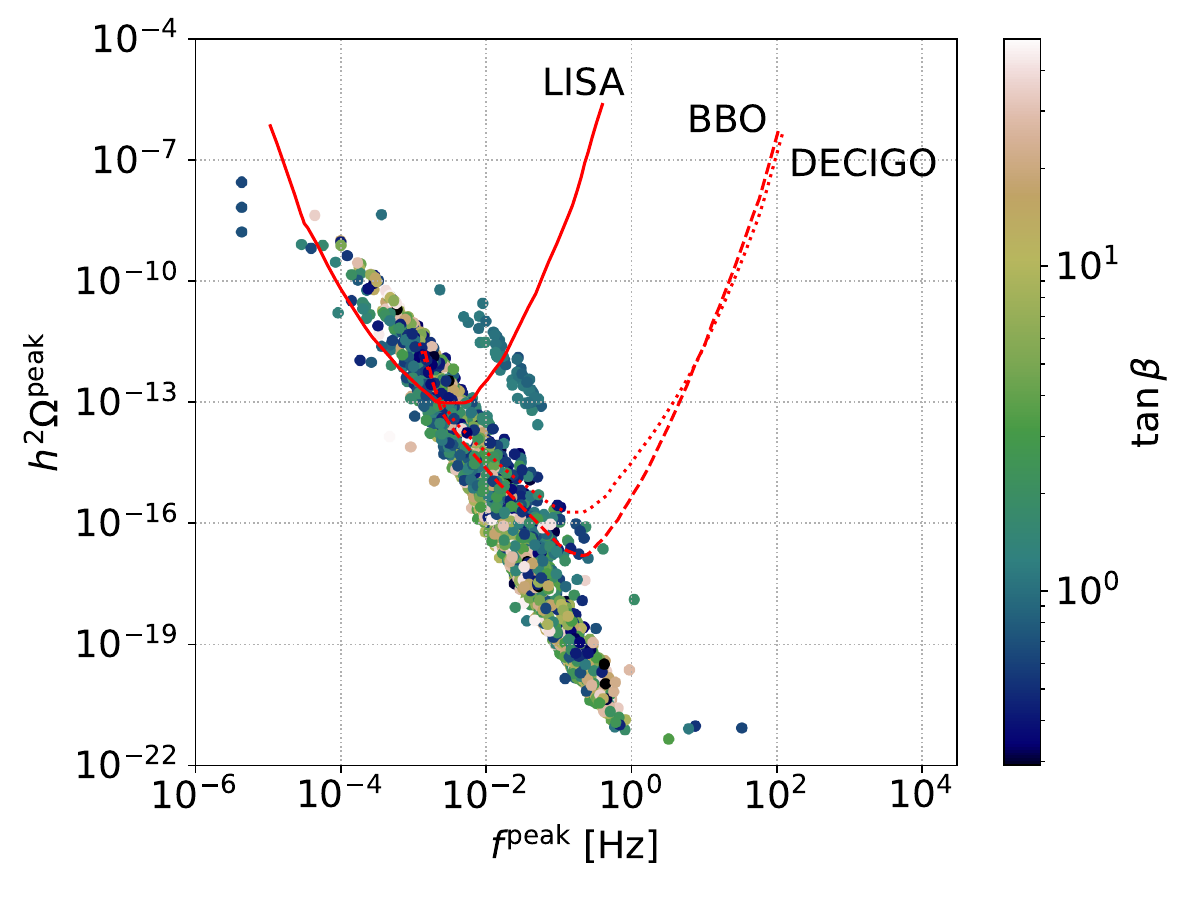}
\vspace*{-2mm}
\caption{The peak amplitude of the GW signal as a function of the peak frequency for the points of the 2HD+a parameter space giving rise to strong first--order phase transitions, compared with the sensitivity curves of LISA, BBO and DECIGO; the color code indicates the value of $\tan\beta$; from Ref.~\cite{Arcadi:2022lpp}.}
\label{fig:GW2HDa}
\vspace*{-3mm}
\end{figure}

In the 2HD+a model discussed in \S\ref{sec:2.3.2}, the light pseudoscalar $a$ and its couplings to the Higgs doublets, $\lambda_{1P}$, $\lambda_{2P}$ and $\lambda_a$, also contribute to the thermal effective potential~\cite{Arcadi:2022lpp}. Strong first--order phase transitions are found for heavy Higgs masses up to about 1 TeV, with smaller mass splittings between the $H$ and $A$ states than in the 2HDM, moderately small negative values of the portal couplings being allowed; the strength of the transition increases slowly with the mass of the light pseudoscalar, and moderate values of its mixing angle with the doublet pseudoscalar are favored. As shown in Fig.~\ref{fig:GW2HDa}, the range of GW amplitudes and frequencies is similar to the one of the 2HDM, and a part of the parameter space can be probed by LISA, BBO and DECIGO. This model thus provides an example in which the same parameters are probed in three complementary ways: by the searches for the heavy and light Higgs bosons at the LHC, by DM searches in astrophysics, and by the future GW interferometers.

\subsubsection{More on the Higgs portal to dark matter: the EFT approach}
\label{sec:cosmo-DM}


Cosmological and astrophysical observations, from the rotation curves of galaxies and the dynamics of galaxy clusters to gravitational lensing and the anisotropies of the cosmic microwave background, point towards the existence of a matter component distinct from ordinary baryonic matter, whose relic abundance is measured by the Planck satellite to be~\cite{Planck}
\beq
\Omega_{\rm DM}h^2=0.120\pm0.001\, ,
\label{eq:OmegaDM}
\eeq
corresponding to about 25\% of the energy budget of the Universe. It is commonly believed that this DM is made of a new particle, stable at least on cosmological scales, neutral, cold and with very suppressed interactions with the SM states; the SM does not contain such a particle, the neutrinos being too light. A compelling solution is offered by weakly interacting massive particles (WIMPs) with masses in the vicinity of the electroweak scale, whose relic abundance is generated through the freeze--out mechanism and is related to a single particle physics input, their thermally averaged annihilation cross section~\cite{DMreview,Arcadi:2017kky}.


It is extremely tempting to consider that the two major issues of particle physics, the origin of particle masses and the nature of the DM, are intimately related, and that the Higgs bosons serve as mediators or portals to the DM~\cite{DMreview}. To make the DM states absolutely stable, a discrete symmetry is invoked under which they are odd while all SM particles are even. If the DM particle is not charged under the electroweak group, the Higgs sector allows the interactions between pairs of DM particles and SM particles to be accommodated in a minimal way: the DM states annihilate into SM fermions and gauge bosons through the $s$--channel exchange of Higgs bosons, which also mediate their elastic scattering on nuclei, searched for in direct detection experiments, and, if they are light enough, the Higgs bosons decay invisibly into them at colliders.

In the simplest scenario, the Higgs sector is the SM one and the DM particle, an electroweak singlet of spin 0, $\frac12$ or 1, is described by an effective Lagrangian with only two parameters, its mass and its coupling to the Higgs boson; see Ref.~\cite{Criado:2021trs} for a complete effective field theory of DM. This effective, simple and economical scenario can be considered as a prototype WIMP model. In the fermionic case, the coupling is not renormalizable and the theory must be completed in the ultraviolet, for instance by extending the Higgs sector with a singlet, as in the models of \S\ref{sec:2.1}, or with a second doublet and a pseudoscalar, as in the 2HD+a model of \S\ref{sec:2.3.2}. All these scenarios, and their constraints from colliders and astroparticle physics, have been discussed in detail in our review~\cite{DMreview}, to which we refer for a complete discussion. 

Here, we simply illustrate the interplay between the LHC and astrophysics with the minimal model--independent and effective Higgs portal in which the DM particle is a real scalar $S$, a vector $V$ or a fermion $\chi$ (of Dirac or Majorana type), and its interactions with the SM Higgs doublet $\Phi$ are described by the Lagrangians
\bea
\Delta{\cal L}_S&=&-\frac12M_S^2S^2-\frac14\lambda_SS^4-\frac14\lambda_{HSS}\,\Phi^\dagger\Phi\,S^2\, , \nonumber \\
\Delta{\cal L}_V&=&\frac12M_V^2V_\mu V^\mu+\frac14\lambda_V(V_\mu V^\mu)^2+\frac14\lambda_{HVV}\,\Phi^\dagger\Phi\,V_\mu V^\mu\, , \nonumber \\
\Delta{\cal L}_\chi&=&-\frac12M_\chi\bar\chi\chi-\frac14\frac{\lambda_{H\chi\chi}}{\Lambda}\,\Phi^\dagger\Phi\,\bar\chi\chi\, .
\label{eq:HPortalL}
\eea
A discrete $Z_2$ symmetry, under which the DM particle is odd and the SM fields are even, ensures the stability of the DM. The self--interaction terms $S^4$ and $(V_\mu V^\mu)^2$ play no role here. The scalar model is renormalizable, while in the fermionic case the Higgs--portal operator has dimension five and is suppressed by the scale $\Lambda$ of the new physics; a renormalizable vector model requires $V_\mu$ to be the gauge boson of a dark U(1) symmetry, spontaneously broken by a dark Higgs field that mixes with the SM Higgs boson. After electroweak symmetry breaking, the physical DM masses are 
\beq
m_S^2=M_S^2+\frac14\lambda_{HSS}v^2\, , \ m_V^2=M_V^2+\frac14\lambda_{HVV}v^2 \, \  
m_\chi=M_\chi+\frac{1}{4\Lambda}\lambda_{H\chi\chi}v^2 \, , ~ 
\eeq
so that, for each spin, the model is described by only two parameters, the DM mass $M_X$ and its coupling to the Higgs boson $\lambda_{HXX}$~\cite{DMreview}.

If the DM particles are light enough, $M_X\leq\frac12M_h$, the Higgs boson decays invisibly into them, with the partial widths~\cite{DMreview}
\bea
\Gamma_{\rm inv}(h\to SS)&=&\frac{\lambda_{hSS}^2\,v^2\,\beta_S}{64\pi\,M_h}\, , \nonumber \\
\Gamma_{\rm inv}(h\to\chi\chi)&=&\frac{\lambda_{h\chi\chi}^2\,v^2\,M_h\,\beta_\chi^3}{32\pi\,\Lambda^2}\, , \nonumber \\
\Gamma_{\rm inv}(h\to VV)&=&\frac{\lambda_{hVV}^2\,v^2\,M_h^3\,\beta_V}{256\pi\,M_V^4}\left(1-4\frac{M_V^2}{M_h^2}+12\frac{M_V^4}{M_h^4}\right),
\label{eq:Ginv}
\eea
where $\beta_X\!=\!(1\!-\!4M_X^2/M_h^2)^{1/2}$ is the velocity of the DM particle; the invisible branching ratio is ${\rm BR}(h\to{\rm inv})\!=\!\Gamma_{\rm inv}/(\Gamma_{\rm inv}\!+\!\Gamma_h^{\rm SM})$ with $\Gamma_h^{\rm SM}\simeq4.1$ MeV. The same Higgs exchange mediates the DM elastic scattering on nucleons $N$, which is searched for in direct detection experiments. Integrating out the Higgs boson, one obtains effective couplings of the DM to the light quarks and gluons, and the spin--independent DM--nucleon cross sections~\cite{Djouadi:2011aa,DMreview}
\bea
\sigma^{\rm SI}_{SN}=\frac{\lambda_{hSS}^2}{16\pi M_h^4}\frac{m_N^4f_N^2}{(M_S\!+\!m_N)^2}\, ,\
\sigma^{\rm SI}_{VN}=\frac{\lambda_{hVV}^2}{16\pi M_h^4}\frac{m_N^4f_N^2}{(m_V\!+\!m_N)^2}\, ,\
\sigma^{\rm SI}_{\chi N}=\frac{\lambda_{h\chi\chi}^2}{4\pi\Lambda^2M_h^4} \frac{m_N^4m_\chi^2f_N^2}{(m_\chi\!+\!m_N)^2}\, ,~~~
\label{eq:sigmaSI}
\eea
where $f_N\approx0.3$ parameterizes the Higgs--nucleon coupling. Since both $\Gamma_{\rm inv}$ and $\sigma^{\rm SI}_{XN}$ are proportional to $\lambda_{hXX}^2$, a limit on the invisible Higgs branching ratio can be translated into a limit on the DM--nucleon cross section that is independent of the coupling, and directly compared with the results of direct detection experiments. Invisible Higgs decays can be probed in three complementary ways: through the total Higgs width, through the global fit of the Higgs signal strengths, and through direct searches for Higgs production with missing transverse energy, as discussed in \S\ref{sec:1.3.2}.


As seen there, the direct searches for invisible Higgs decays and the global fits of the Higgs couplings exclude invisible branching ratios of the order of 10--15\%, depending on whether the Higgs couplings to fermions and gauge bosons are also allowed to be modified or not; in the minimal Higgs--portal scenario where the couplings are SM--like, one obtains ${\rm BR}(h\to{\rm inv})\lsim10\%$, a factor of two improvement compared to the limit of 20\% that was available at the time of our DM review~\cite{DMreview}. 

\begin{figure}[!h]
\centering
\includegraphics[width=0.6\textwidth]{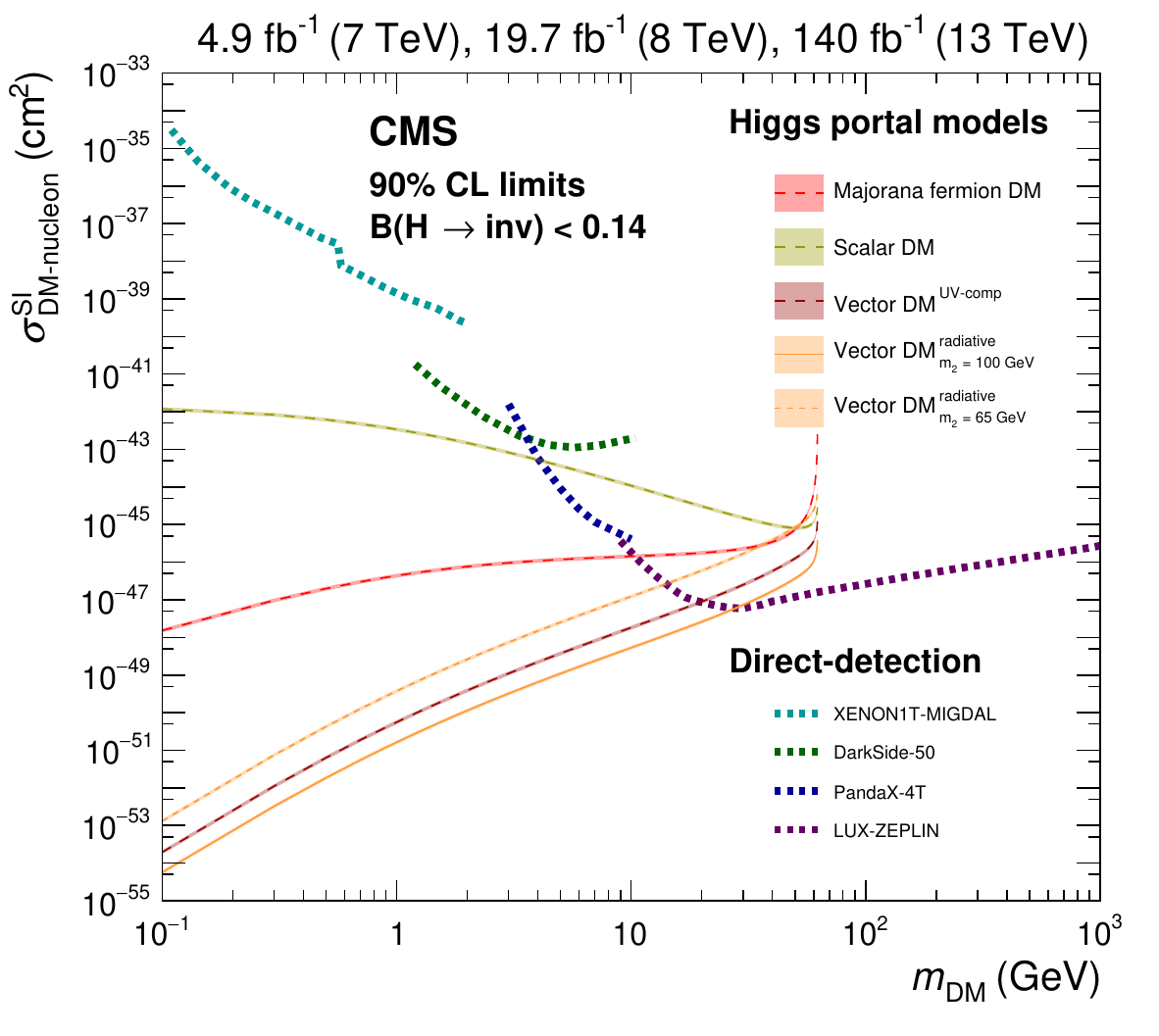}
\vspace*{-3mm}
\caption{Upper limits at 90\% CL on the spin--independent DM--nucleon cross section as a function of the DM mass, derived from the CMS limit on ${\rm BR}(h\to{\rm inv})$ for scalar, fermion and vector (in two UV--complete models) DM, compared with the limits from direct detection experiments~\cite{CMSinv}.}
\label{fig:HiggsPortalDD}
\vspace*{-3mm}
\vspace*{-3mm}
\end{figure}

Since the invisible Higgs width and the spin--independent DM--nucleon cross section are both proportional to the square of the Higgs--DM coupling, eqs.~(\ref{eq:Ginv}) and (\ref{eq:sigmaSI}), the limits on the invisible branching ratio can be translated into upper limits on the DM--nucleon cross section for DM masses below $\frac12M_h$, independently of the coupling. These limits are compared with those of direct detection experiments in Fig.~\ref{fig:HiggsPortalDD}~\cite{CMSinv}. For the vector DM case, the effective approach violates unitarity, and two UV--complete models have been considered, in which the vector is the gauge boson of a dark U(1) symmetry broken by a dark Higgs field mixing with the SM Higgs boson~\cite{Baek:2012se,DiFranzo:2015nli}. 

We have shown that, once it is defined with an explicit new physics scale, the EFT reproduces in the relevant parameter range the results of such UV--complete models, with a dark U(1) or SU($N$) gauge boson or with a coupling induced at one loop by heavy vector--like fermions~\cite{Arcadi:2020jqf,Arcadi:2021mag,Arcadi:2023vdm}. This is illustrated in the right panel of Fig.~\ref{fig:darkphoton}: for ${\rm BR}(h\to{\rm inv})=10\%$, the DM--nucleon cross section obtained in a scan of the dark U(1) model can be orders of magnitude smaller than in the effective theory, which appears as its limiting case~\cite{Arcadi:2023vdm}. 

The collider limits exclude cross sections between $10^{-45}$ and $10^{-42}$ cm$^2$ depending on the DM mass $m_\chi$ and spin and are much stronger than the direct detection limits for $m_\chi \lsim 10$ GeV, where the nuclear recoil energy becomes too small to be detected; in this region, only the experiments exploiting the Migdal effect, such as XENON1T~\cite{XENON:2019zpr}, or low--threshold detectors such as DarkSide--50~\cite{DarkSide-50:2022qzh}, are sensitive. At larger masses, the direct detection experiments PandaX--4T~\cite{PandaX-4T:2021bab} and LUX--ZEPLIN~\cite{LZ:2022ufs} are more sensitive. 

\begin{figure}[!h]
\vspace*{-.3cm}
\centering
\includegraphics[width=0.45\textwidth]{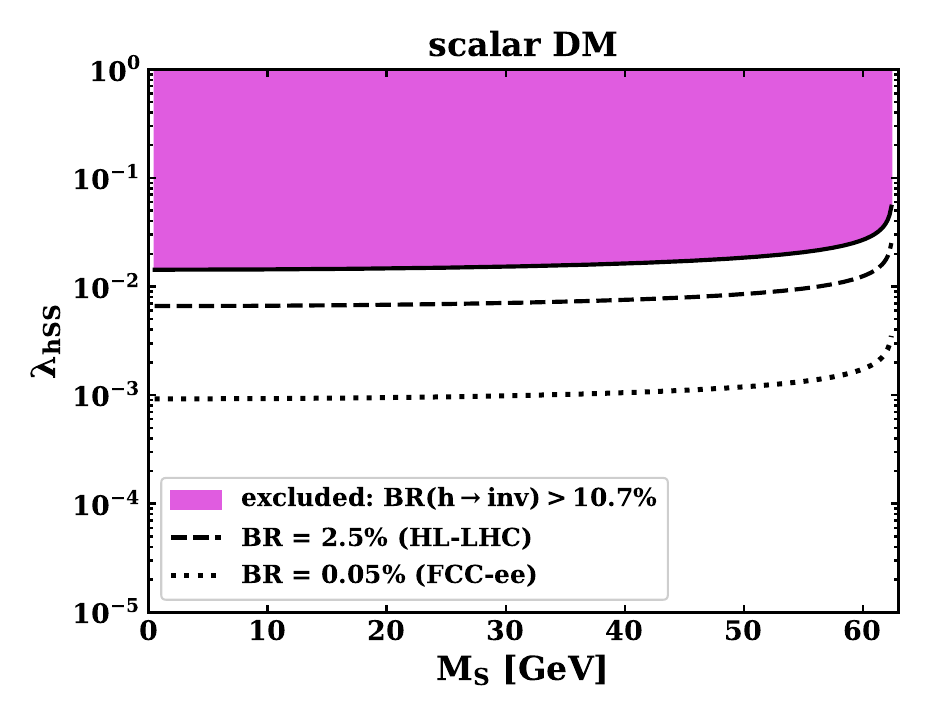}\\[-5mm]
\includegraphics[width=0.45\textwidth]{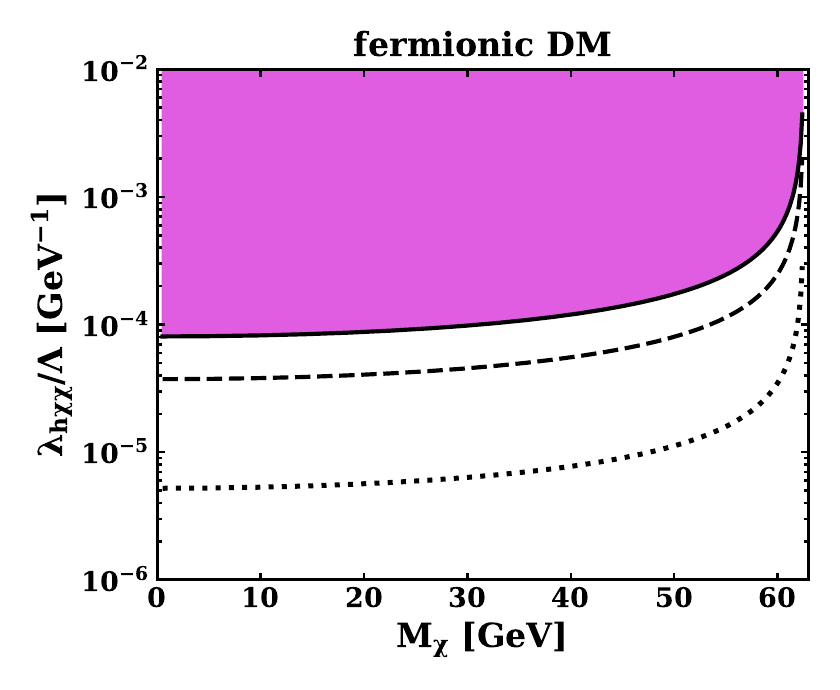}\hfill
\includegraphics[width=0.45\textwidth]{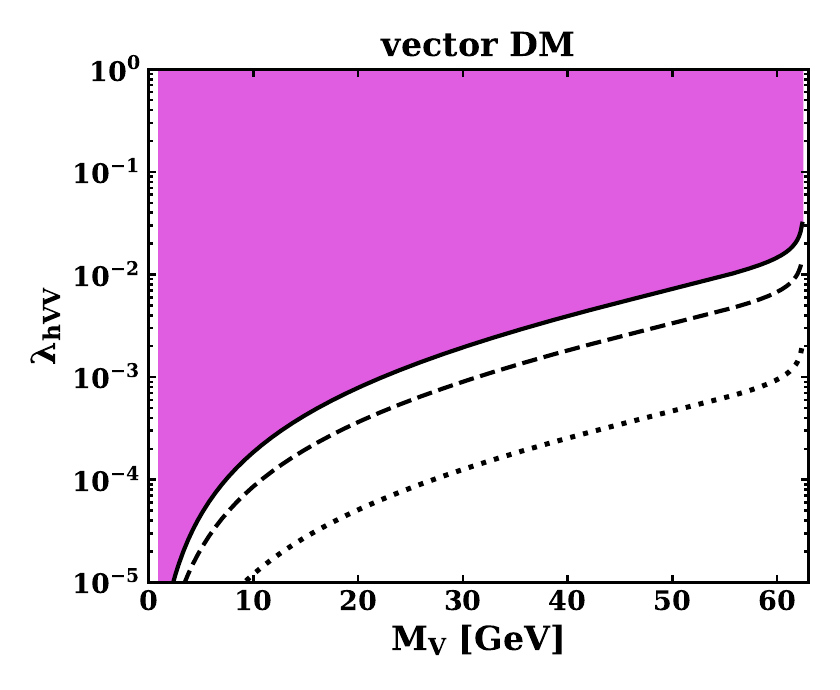}
\vspace*{-3mm}
\caption{The regions of the planes $[M_X,\lambda_{hXX}]$ for scalar (top), fermionic (bottom left) and vector (bottom right) DM interacting via the Higgs portal and excluded by ${\rm BR}(h\to{\rm inv})>10.7\%$ (magenta), and the expected sensitivities of 2.5\% at the HL--LHC (dashed) and 0.05\% at the FCC--ee (dotted); updated from Ref.~\cite{DMreview}.}
\label{fig:HiggsPortal}
\vspace*{-.6cm}
\end{figure}

The constraints in the planes $[M_X,\lambda_{hXX}]$ of the effective Higgs--portal models are shown in Fig.~\ref{fig:HiggsPortal}, together with the sensitivities expected at the HL--LHC, about 2.5\%, and at the FCC--ee, about 0.05\%; FCC--hh would further improve the latter by a factor of about two, see \S\ref{sec:FCChh}. Combined with the requirement of the correct relic density, these constraints exclude the minimal Higgs--portal scenarios for DM masses below $\frac12 M_h$, except in the narrow region close to the Higgs resonance, $M_X\approx\frac12 M_h$, where the annihilation cross section is enhanced; heavier DM particles remain viable, and are mostly constrained by direct detection experiments~\cite{DMreview}. This is a nice example of the complementarity between collider and astroparticle physics searches for DM.

The minimal Higgs--portal EFT is, however, only the simplest member of a much larger class. If the DM particle interacts with the SM through heavy mediators of mass $\Lambda$, the most general description is an EFT that contains, besides the dimension--4 Higgs portal, all the gauge--invariant operators built from the SM fields and a $Z_2$--odd DM field~\cite{Duch:2014xda,Brod:2017bsw}. A complete and non--redundant basis of such operators up to dimension six has been constructed in Ref.~\cite{Criado:2021trs} for a DM particle of spin 0, $\frac12$ or 1 belonging to an electroweak multiplet of arbitrary isospin and hypercharge. For a real scalar singlet $S$, there are twelve operators: besides $S^2|\Phi|^2$, the dimension--6 operators $S^2|\Phi|^4$ and $S^2\,\Box|\Phi|^2$, the Yukawa--like operators $S^2\bar F_L\Phi f_R$ and the couplings of $S^2$ to the gauge field strengths and their duals. 

The additional operators can change the picture significantly: the derivative operator $S^2\,\Box|\Phi|^2$, which dominates for pseudo--Nambu--Goldstone DM, contributes to the annihilation and to the invisible Higgs decay, but its contribution to direct detection is suppressed by the small momentum transfer~\cite{Gross:2017dan}, while the Yukawa--like operators allow annihilation into heavy fermions and may interfere destructively with the Higgs portal in DM--nucleon scattering: while the minimal Higgs portal is excluded by direct detection for scalar masses below the TeV scale, combinations of two operators reopen regions with the correct relic density~\cite{Criado:2021trs}, the invisible Higgs decay limit becoming then the main constraint for $M_S<\frac12 M_h$. The operators coupling the DM to gluons are probed instead by monojet searches at the LHC, which imply $M_S\gsim20$ GeV when the relic density constraint is imposed. For electroweak multiplets, these operators also generate the mass splittings between the charged and neutral components that are needed to evade the $Z$--mediated direct detection limits, and they can then dominate over the gauge interactions~\cite{Criado:2021trs}. The constraints on the minimal Higgs portal should thus be viewed as a benchmark.

\clearpage

\subsubsection{More on the Higgs portal to dark matter: dark photons}
\label{sec:cosmo-DM2}

The Higgs portal is not restricted to invisible decays into stable DM particles as above. The operator $\Phi^\dagger\Phi$ is the lowest--dimension gauge invariant operator through which the SM can couple to a hidden sector, together with the hypercharge field strength $B_{\mu\nu}$ and the neutrino portal $\bar L\tilde\Phi$~\cite{Patt:2006fw}. Because the total width of the SM Higgs is so small, $\Gamma_h\simeq4.1$ MeV, a tiny coupling to the hidden states is sufficient to induce ``exotic'' decays with branching ratios that can reach the 10\% level, whose products are partly or completely visible~\cite{Curtin:2013fra,Cepeda:2021rql}.

\begin{figure}[!h]
\centering
\vspace*{-1mm}
\begin{minipage}[c]{0.53\textwidth}\centering\includegraphics[width=\textwidth]{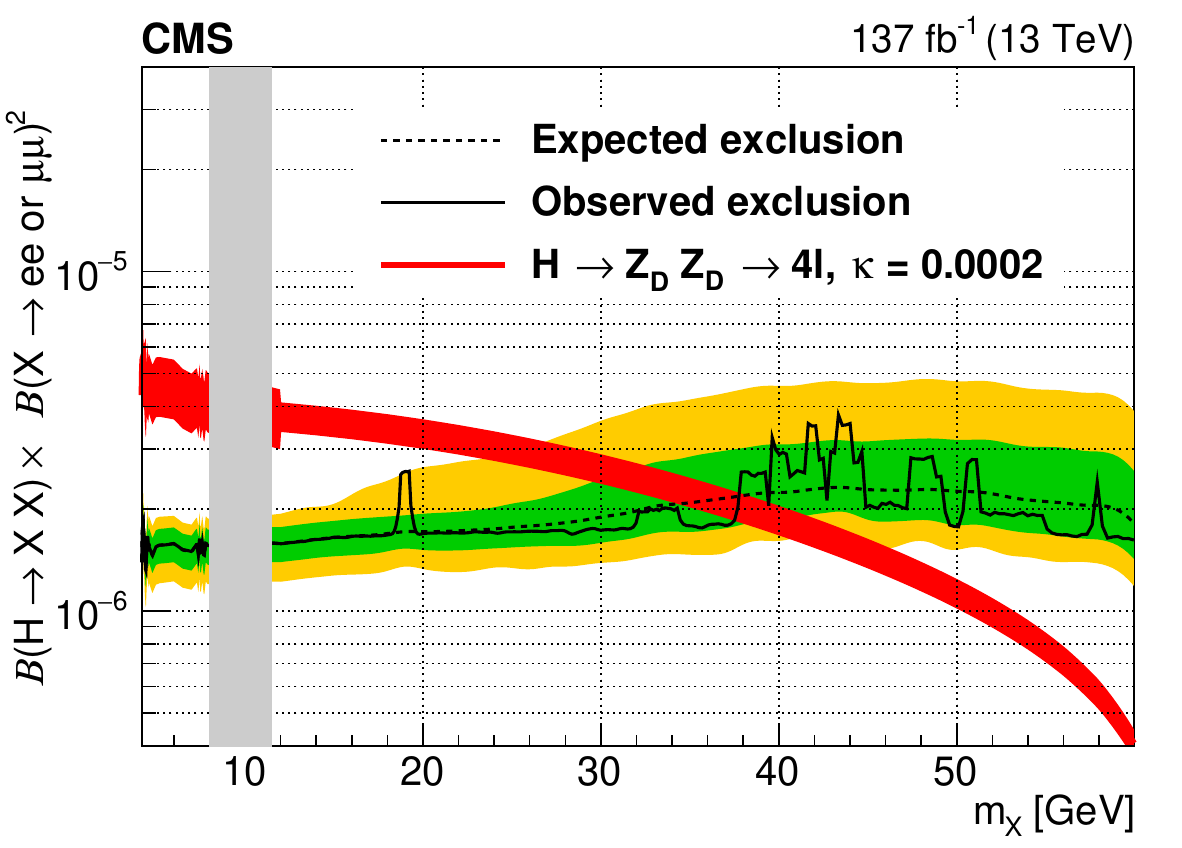}\end{minipage}\hfill
\begin{minipage}[c]{0.43\textwidth}\centering\includegraphics[width=\textwidth]{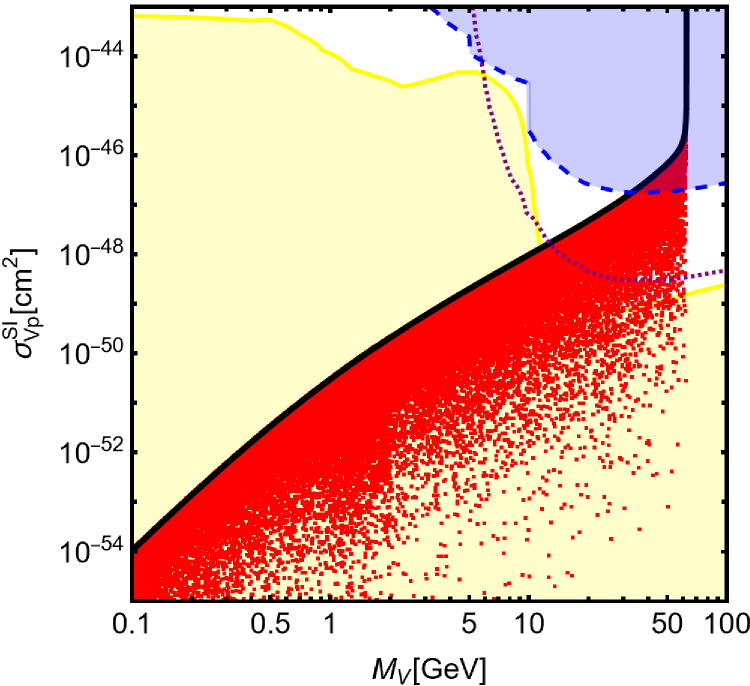}\end{minipage}
\vspace*{-1mm}
\caption{Left: observed and expected 95\%CL limits on ${\rm BR}(h\!\to \!XX)\!\times\!{\rm BR}(X\!\to \!ee\;{\rm or}\;\mu\mu)^2$ as a function of the new  $X$ boson mass from a CMS search in four--lepton final states with 137 fb$^{-1}$; the red band is the prediction of the hidden Abelian Higgs model with $X=Z_D$ and a Higgs--mixing parameter $\kappa=2\times10^{-4}$, and the grey band the excluded $\Upsilon$ region~\cite{CMS:2021pcy}. Right: the spin--independent DM--nucleon cross section for ${\rm BR}(h\!\to{\rm inv})\!=\!10\%$ obtained in a scan of the dark U(1) model of vector DM (red points), compared with the prediction of the effective Higgs portal (black line), the LZ/XENON1T exclusion (blue region), the expected DARWIN sensitivity (dotted purple line) and the neutrino floor (yellow region)~\cite{Arcadi:2023vdm}.}
\label{fig:darkphoton}
\vspace*{-1mm}
\end{figure}

A first class is the decay of the Higgs boson into pairs of light scalars or pseudoscalars, $h\to ss$ or $aa$, which then decay into SM particles, leading to final states such as $4b$, $2b2\tau$, $2b2\mu$, $4\tau$, $2\mu2\tau$, $4\mu$ or $4\gamma$; these are expected in the singlet extensions of the SM, the 2HD+a model and the NMSSM, and the corresponding searches have been discussed in \S\ref{sec:2.1.2}, \S\ref{sec:2.3.2} and \S\ref{sec:NMSSM}. A second class involves a dark photon $Z_D$, the gauge boson of a hidden U(1)$_D$ symmetry broken by a dark Higgs field: in this ``hidden Abelian Higgs model'', $Z_D$ couples to the SM through its kinetic mixing $\epsilon$ with the hypercharge boson, and the dark Higgs mixes with the SM Higgs boson, inducing the decays $h\to ZZ_D$ and $h\to Z_DZ_D$, with $Z_D\to\ell^+\ell^-$~\cite{Curtin:2014cca}; if the kinetic mixing is forbidden by a discrete symmetry, $Z_D$ is stable and is the vector DM discussed above. ATLAS and CMS have searched for these decays in four--lepton final states with $M_{Z_D}=1$--60 GeV with the Run~II data and set constraints on the kinetic and Higgs mixing parameters that are complementary to those from low--energy experiments~\cite{ATLAS:2021ldb,CMS:2021pcy}. As shown in  Fig.~\ref{fig:darkphoton} (left), CMS excludes values of ${\rm BR}(h\to Z_DZ_D)\times{\rm BR}^2(Z_D\to ee,\mu\mu)$ above a few times $10^{-6}$, and hence Higgs--mixing parameters $\kappa>4\times10^{-4}$ in the scenarios where the Higgs mixing dominates; this is a unique constraint from the LHC, the searches for $Z_D$ in the Drell--Yan process being more sensitive to $\epsilon$~\cite{CMS:2021pcy}.

 If the dark photon is massless, it does not mix with the photon but it can couple to the Higgs boson through loops of heavy dark--sector particles, leading to the decay $h\to\gamma\gamma_D$ with a single photon and missing transverse energy~\cite{Gabrielli:2014oya}; the combination of the ATLAS searches in the $ZH$ and VBF channels gives ${\rm BR}(h\to\gamma\gamma_D)<1.3\%$ at 95\%CL~\cite{ATLAS:2024ggd}, and CMS obtains a comparable limit~\cite{CMS:2020krr}.

A third, rapidly developing, class is that of long--lived particles. In hidden valley scenarios~\cite{Strassler:2006im,Strassler:2006ri} and in models of neutral naturalness in which the top partners are not colored~\cite{Craig:2015pha}, the Higgs boson decays into light hidden states that are long--lived because of their very weak couplings to the SM and decay into SM particles far from the interaction point, leading to displaced vertices in the tracker, in the calorimeters or in the muon spectrometers. These almost background--free signatures require dedicated triggers and reconstruction; the searches performed with the Run~II data exclude branching ratios down to the per--mille level for proper decay lengths in the range from a few centimeters to a few meters~\cite{ATLAS:2024itc,CMS:2024dark}. No signal has been observed so far, and the HL--LHC is expected to reach branching ratios as small as $10^{-5}$--$10^{-6}$ in some channels~\cite{CepedaHLLHC}.

At the future $e^+e^-$ Higgs factories, the Higgs--strahlung process allows the Higgs boson to be tagged through the mass recoiling against the $Z$ boson, independently of its decay products. All exotic decays, including those with soft or unusual final states that are difficult to trigger on at hadron colliders, can then be searched for in a model--independent way, with sensitivities to branching ratios of order $10^{-4}$--$10^{-5}$ for many channels~\cite{Liu:2016zki}.

\newpage
\clearpage
\renewcommand{\thesection}{}
\section{Epilogue}

Almost fifteen years after its discovery, the Higgs boson has gone from a hypothesis, and the ``\emph{objet de tous nos d\'esirs}'', to one of the best studied particles in physics. We summarize here what has been learned about the Higgs sector and what remains to be learned.

The particle observed by ATLAS and CMS in 2012 has, at the level of precision reached so far, all the properties of the SM Higgs boson. Its mass, measured with a precision of about one per mille, lies in the range indicated by the electroweak precision data, a remarkable test of the theory at the quantum level, and in the range where the Higgs boson is observable in many channels, a lucky circumstance that allowed a rich program of measurements. Its spin is zero, its couplings are predominantly even under CP transformations, and its couplings to the gauge bosons and to the fermions of the third generation, and more recently to muons, have been measured with a precision of five to ten percent and follow the pattern predicted by the mass generation mechanism. These achievements rely on the large data samples collected at the LHC, on the progress in the experimental techniques and on the impressive improvement of the theoretical predictions, which now reach NNLO accuracy in QCD for the main production and decay channels, and even N$^3$LO in some cases.

The discovery also had immediate implications for the SM as a whole. A fourth generation of fermions is excluded by tens of standard deviations, so that the fermion spectrum appears to be complete and new heavy fermions can only be vector--like, with masses that are not generated by the Higgs mechanism. With the measured Higgs boson and top quark masses, the SM can be extrapolated up to the Planck scale without inconsistency, but the electroweak vacuum lies close to the boundary between stability and metastability, its fate depending crucially on the top quark mass. The total Higgs width is constrained indirectly to be of the expected size, the invisible decays are limited to about 10\%, and only large deviations of the trilinear self--coupling, which shapes the scalar potential, are excluded so far.

The measured mass of 125 GeV is compatible with the upper bound on the lightest Higgs mass in the minimal SUSY extension of the SM, but it requires large radiative corrections from heavy or strongly mixed stops, at the price of some fine--tuning. Taking it as an input, the MSSM Higgs sector can be described in the hMSSM approach by only two parameters, $M_A$ and $\tb$, a simple and largely model--independent framework for the LHC searches. The SM--like $h$ couplings push the model towards the decoupling regime, and the direct searches for the heavier $H,A,H^\pm$ states exclude masses below about 600 GeV for all $\tb$ values and much larger masses at high $\tb$. The interference effects in various channels, the decays into superparticles and the non--minimal models, such as the NMSSM with its singlet--like states, nevertheless leave room for an extended Higgs sector at the weak scale.

The non--supersymmetric extensions of the Higgs sector by singlets, a second doublet, or a doublet and a singlet are constrained in a similar way: the coupling measurements limit the singlet--doublet mixing and enforce the alignment limit in the 2HDM, while the direct searches for the heavy states, including their decays into lighter Higgs bosons, constrain their masses and mass splittings. The 2HDM plus a singlet, with possibly light scalar or pseudoscalar states mixing with the Higgs doublets, provides a simple and consistent framework for dark matter, and the searches for exotic Higgs decays and for light states are an important complement. The Higgs portal connects the collider searches for invisible Higgs decays with the direct detection of dark matter, the LHC being particularly constraining for light invisible particles. Other, more ``radical'' extensions are constrained as well. 

As for the path forward, the high--luminosity LHC will measure most Higgs couplings with a precision of a few percent and give a first access to the trilinear Higgs coupling, while extending the reach for new Higgs bosons. A Higgs factory, long discussed in Japan and in China and now the preferred option in Europe with the FCC--ee at CERN, will improve the precision on the couplings by an order of magnitude, reaching the per--mille level for the gauge boson couplings, determine the total width and the invisible decays in a model--independent way and, with its runs at the $Z$ pole and at the $WW$ and $t\bar t$ thresholds, test the SM at the quantum level with unprecedented accuracy; its top run also gives access to the top Yukawa and trilinear Higgs couplings. A subsequent hadron collider, such as the FCC--hh, will then determine the self--coupling at the level of a few percent, measure the rare Higgs decays with percent accuracy and explore the multi--TeV range for heavy Higgs bosons and other new particles, while linear colliders and a muon collider would provide alternative or complementary paths. Beyond colliders, the Higgs field plays a central role in cosmology: it could be responsible for inflation, it determines the nature of the electroweak phase transition, which could be of first order in extensions of the SM and lead to observable gravitational waves, and it may be the portal to the dark sector.

The discovery of the Higgs boson and the absence of any sign of new physics at the LHC have changed the landscape of particle physics. The SM has emerged as a consistent and remarkably successful theory up to very high energies, but it leaves unanswered the questions that motivated the search for physics beyond it: the hierarchy of scales, the flavor structure, the nature of dark matter and the origin of the matter--antimatter asymmetry. The Higgs sector, the least tested part of the model, is the one most directly connected to these questions and the one in which the largest improvements are expected. Whether the precision measurements confirm the SM to the per--mille level or reveal deviations, the Higgs sector will remain the main guide in the exploration of the energy frontier.

What nature has in store for us at higher energies remains, however, unknown, and the way to find out is less clear than ever. The LHC was a ``no--lose'' machine: unitarity guaranteed that the Higgs boson, or whatever does its job, would show up at the TeV scale. No such criterion tells us today where the new physics lies, nor which machine would reveal it. We should nevertheless go ahead: a Higgs factory followed by a hadron collider in the same tunnel, combining precision and energy, appears to be the best plan that we have.

In this sense, the discovery and the measurements reviewed here are a first epilogue to the long search for the Higgs boson, which started half a century ago with the first studies of its profile~\cite{Ellis:1975ap}. They are also an epilogue to the two Tomes of the ``Anatomy of Electroweak Symmetry Breaking'', published on the eve of the LHC, whose main question, the existence of the Higgs boson and its basic properties, has now been answered in the affirmative. It will hopefully not be the last one: the Higgs factory, the higher--energy machines that will follow and whatever else the future holds for us will certainly call for further epilogues.
\smallskip

\noindent {\bf Acknowledgments}: This work is supported by the Spanish grant PID2024-161668NB-I00. I thank all the collaborators with whom I have worked in recent years and written some of the papers on the subjects discussed in this review; in particular, thanks go to Giorgio Arcadi, John Ellis and Martti Raidal. I also thank my colleagues at the University of Granada, especially Jos\'e Ignacio Illana, for their support. Finally, I would like to thank Claude Anthropic for invaluable help in collecting the bibliography, editing the text and making a number of figures; all of this was reviewed and edited by the author, who takes full responsibility for the content of the review. Once again: \textit{In memoriam} Peter M. Zerwas.

\newpage
\renewcommand{\baselinestretch}{1.0}\selectfont
\setstretch{0.9}

\end{document}